\documentclass[
  aps,
  prl,
  reprint,
  superscriptaddress,
  longbibliography,
  floatfix
]{revtex4-2}
\usepackage{array}[=2016-10-06]
\usepackage{ragged2e}
\usepackage{mathtools}
\usepackage{amsmath,amssymb,bm}
\usepackage{booktabs}
\usepackage{graphicx}
\usepackage{xcolor}

\usepackage[colorlinks=true,citecolor=blue,linkcolor=blue,urlcolor=blue]{hyperref}
\hypersetup{
  pdftitle={Spin-group symmetry indicated magnetic-order orientation enantiomers},
  pdfauthor={Zhixian Yu, Minzhe Cai, Ruixi Pu, Yuanze Song, Xiangang Wan, Feng Tang}
}

\begin{document}

\title{Spin-group symmetry indicated magnetic-order orientation enantiomers}

\author{Zhixian Yu}
\thanks{These authors contributed equally to this work.}
\affiliation{National Laboratory of Solid State Microstructures and School of Physics, Nanjing University, Nanjing 210093, China}
\affiliation{Collaborative Innovation Center of Advanced Microstructures, Nanjing University, Nanjing 210093, China}
\author{Minzhe Cai}
\thanks{These authors contributed equally to this work.}
\affiliation{National Laboratory of Solid State Microstructures and School of Physics, Nanjing University, Nanjing 210093, China}
\affiliation{Collaborative Innovation Center of Advanced Microstructures, Nanjing University, Nanjing 210093, China}
\author{Ruixi Pu}
\affiliation{National Laboratory of Solid State Microstructures and School of Physics, Nanjing University, Nanjing 210093, China}
\affiliation{Collaborative Innovation Center of Advanced Microstructures, Nanjing University, Nanjing 210093, China}
\author{Yuanze Song}
\affiliation{National Laboratory of Solid State Microstructures and School of Physics, Nanjing University, Nanjing 210093, China}
\affiliation{Collaborative Innovation Center of Advanced Microstructures, Nanjing University, Nanjing 210093, China}
\author{Xiangang Wan}
\affiliation{National Laboratory of Solid State Microstructures and School of Physics, Nanjing University, Nanjing 210093, China}
\affiliation{Collaborative Innovation Center of Advanced Microstructures, Nanjing University, Nanjing 210093, China}
\affiliation{Jiangsu Physical Science Research Center, Nanjing, China}
\author{Feng Tang}
\email{fengtang@nju.edu.cn}
\affiliation{National Laboratory of Solid State Microstructures and School of Physics, Nanjing University, Nanjing 210093, China}
\affiliation{Collaborative Innovation Center of Advanced Microstructures, Nanjing University, Nanjing 210093, China}
\affiliation{Jiangsu Physical Science Research Center, Nanjing, China}
\begin{abstract}

Conventional chiral enantiomers, related by spatial reflection yet exhibiting contrasting properties, are a foundational concept across multiple scientific disciplines. Here we propose a new concept of enantiomers in magnets, where magnetic-order orientations (MOOs) serve to distinguish enantiomers underpinned by spin-group symmetries. We introduce Wyckoff MOOs, extending the crystallographic concept of Wyckoff positions to the MOO space, where MOOs related by spin-group symmetries are categorized into equivalent classes. We then tabulate all Wyckoff MOOs for the 1,421 collinear spin space groups (SSGs), and identify 835 collinear SSGs which allow contrasting scalar chiral responses for enantiomers within one Wyckoff MOO. A systematic survey of MAGNDATA identifies 77 structures exhibiting chirality switching between the experimentally reported MOO and their enantiomers. We also perform a complete classification of scalar chiral responses in the MOO space based on the collinear SSGs. First-principles calculations for Cr$_2$O$_3$ and CuFeS$_2$ demonstrate the reversal of chiral optical responses upon switching of the MOO between enantiomers. The nomenclature Wyckoff MOO complements magnetic space groups and SSGs as an alternative symmetry language in characterizing magnetic structures, and can be applied to other physical properties controllable by MOOs.

\end{abstract}

\maketitle

\section{Introduction}

\begin{figure*}[!t]
    \centering
    \includegraphics[width=0.90 \textwidth]{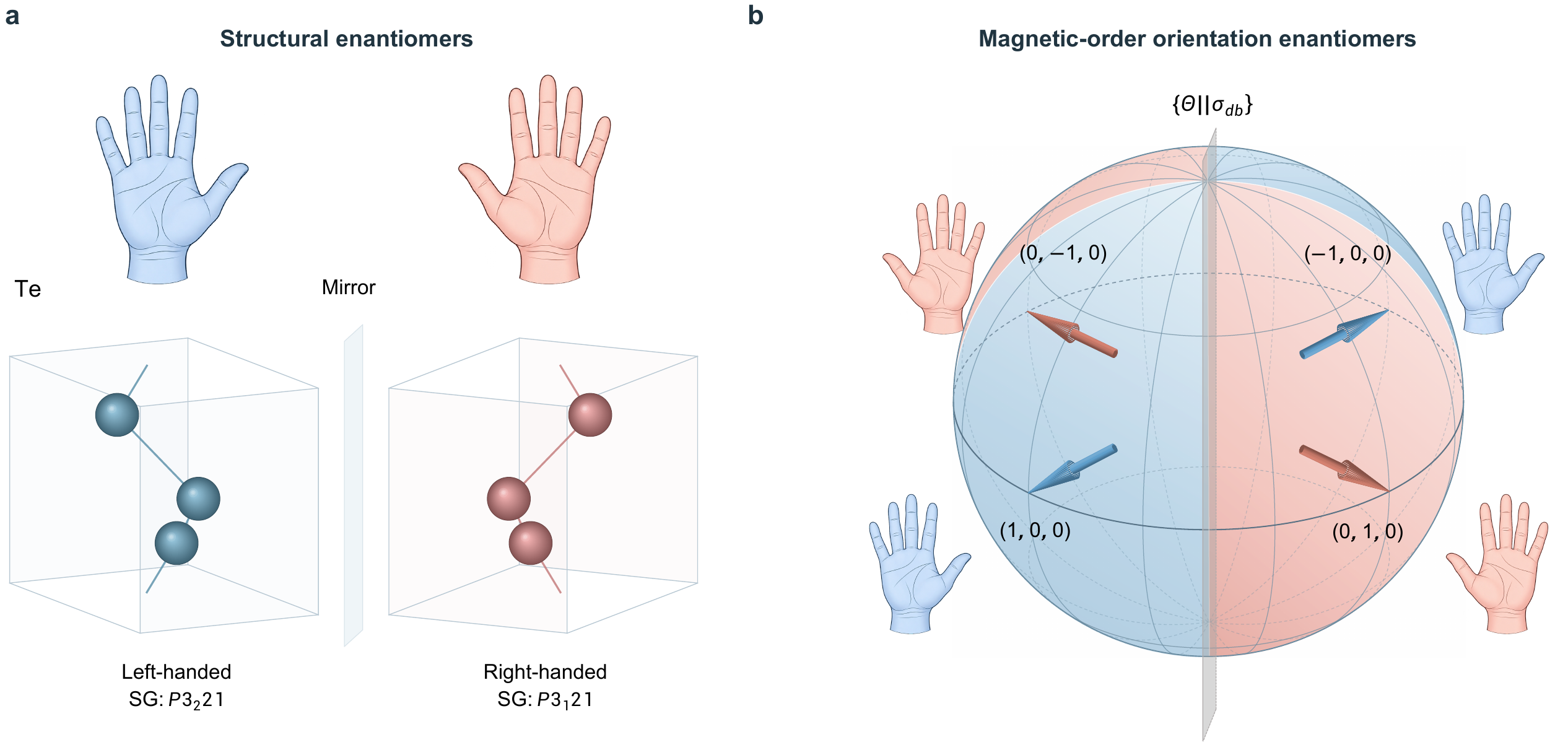}
    \caption{\textbf{Structural enantiomers and spin-group indicated magnetic enantiomers.} \textbf{a}, A chiral structure lacks mirror symmetry and cannot be superimposed on its mirror image by translations and proper rotations, analogous to left and right hands. In elemental crystal Te, the left- and right-handed structures belong to the enantiomeric chiral space groups (SGs) \(P3_221\) and \(P3_121\), respectively, forming a pair of mirror-related structural enantiomers~\cite{Furukawa2021}. \textbf{b}, Spin-group indicated magnetic enantiomers at the \(4b\) Wyckoff MOO of SSG 122.1.2.1.L, corresponding to four orientations \((1,0,0)\), \((0,1,0)\), \((-1,0,0)\), \((0,-1,0)\). These orientations are related by the SPG operation \(\{\varTheta\parallel\sigma_{db}\}\), combining time reversal \(\varTheta\) and diagonal mirror reflection \(\sigma_{db}\), which transforms $(1,0,0)$ to $(0,1,0)$, and  \((-1,0,0)\) to \((0,-1,0)\), respectively. Furthermore, \(\{\varTheta\parallel\sigma_{db}\}\)  imposes a constraint on the SOC-induced responses associated with the related MOOs, for example, the time-reversal-even pseudoscalar responses for  \((1,0,0)\) and \((0,1,0)\) are forced to be opposite in sign, schematically shown by left and right hands.}
    \label{fig:magnetic enantiomer}
\end{figure*}

Symmetry as a fundamental organizing principle provides a systematic basis for classifying and predicting ordered phases and responses under external stimuli~\cite{Bradley1972Mathematical,Nye1985,Bradlyn2017Topological}. In nonmagnetic crystals, the symmetries of the atomic arrangement are described by the 230 crystallographic space groups (SGs). A chiral crystal crystallizes in one of the 65 Sohncke SGs~\cite{Sohncke1879,Flack2003} lacking improper spatial operations and has a non-superimposable mirror-reflected counterpart, forming a pair of structural enantiomers---two crystal structures with opposite handedness that are energetically degenerate yet exhibit contrasting chirality as shown in Fig.~\ref{fig:magnetic enantiomer}a~\cite{Furukawa2021}. The handedness of these structural enantiomers manifests in a variety of chiral responses, ranging from natural optical rotation and circular dichroism to the circular photogalvanic effect and chirality-induced spin selectivity~\cite{Barron2004,Niu2023TeCPGE,Yan2024}.

For magnetic crystals, the symmetry description on chirality must additionally account for magnetic order, and the group-theoretical framework is conventionally based on magnetic space groups (MSGs). By treating spatial inversion, time reversal, and their combined operation on an equal footing, recent studies have classified distinct forms of enantiomorphism in magnetic crystals~\cite{Cheong2025Chirality,Winkler2026Standard}. In such frameworks, however, chirality is treated as an intrinsic property of a given MSG; for example, structural chirality is most directly determined by checking whether the MSG contains improper spatial operations. Yet even for a fixed arrangement of atoms, the magnetic-order orientation (MOO) provides an additional degree of freedom and can be varied independently.
In most materials, the energy scale associated with reorienting the MOO is governed by spin-orbit coupling (SOC) and is typically much smaller than the lattice potential or exchange energy~\cite{Niu2025PRX}. Consequently, changing the MOO is far more feasible than modifying the crystal structure (e.g., rearranging atoms) or altering the entire magnetic pattern (e.g., transitioning from ferromagnetic to antiferromagnetic).
This freedom invites us to revisit enantiomerism in magnets: can two magnetic structures that differ only in their MOO form an enantiomeric pair with opposite chiral responses?

Very recently, spin space groups (SSGs), which allow spin and spatial transformations to be treated independently, have been systematically enumerated and classified~\cite{Xiao2024,Chen2024,Jiang2024}. These developments in SSGs have revealed a variety of novel phenomena. For instance, SSGs provide a unified framework to discover unconventional magnetic phases, ranging from altermagnets to both coplanar and non-coplanar even-/odd-wave magnets~\cite{Smejkal2022Beyond,Song2026Unified,LUO2026odd}. An SSG-based Landau theory for altermagnetism has also been established recently~\cite{McClarty2024Landau}. Furthermore, SSG theory identifies symmetry-enforced multifold band degeneracies in electronic bands~\cite{Xiao2024,Chen2024,Jiang2024} and magnon spectra~\cite{Chen2025Magnons}, constrains the symmetry-adapted forms of response tensors~\cite{Etxebarria2025Crystal,Elcoro2026STENSOR}, and predicts distinctive transport responses such as electric-field-orientation-dependent spin-polarized currents in altermagnets~\cite{Smejkal2022Landscape} and spin filtering in odd-parity magnets~\cite{Brekke2024PWave}. The experimental observation of spin splitting~\cite{Krempasky2024Altermagnetic} and imaging of altermagnetic domains~\cite{Amin2024Nanoscale} in MnTe, together with theoretical predictions of surface altermagnetism~\cite{Lange2026Surface,Hu2026Surface}, further highlight the predictive power of SSGs.
Meanwhile, finite SOC lowers the symmetry of a magnetic material from an SSG to an MSG for a given MOO. Comparing the symmetry-allowed forms of physical responses under the SSG and MSG can disentangle nonrelativistic and SOC-induced effects~\cite{Liu2026Symmetry,Yu2026Identifying}. In this scheme, the MOO must be specified beforehand, typically from experimental measurements.
On the other hand, SSG also constrains how physical properties vary with the MOO, for example, the anomalous Hall conductivity (AHC) and electric polarization exhibit a multipolar dependence on the magnetization direction in ferromagnets and the N\'eel vector in antiferromagnets~\cite{Niu2025PRX,Xiao2026AHNT,Zhang2025Spin,Guo2026Altermagnetic}. Underlying these angular dependences are symmetry relations between magnetic structures at different MOOs, which are connected by the SSG and remain energetically degenerate. Within the same atomic lattice, such symmetry-related magnetic structures can exhibit opposite chiral responses (Fig.~\ref{fig:magnetic enantiomer}b).  Such magnetic states have a crystallographic analogue in structural enantiomers. Therefore, a new scheme is urgently needed to achieve a complete classification of all these enantiomers.

In this work, we present a spin-group-based framework that enables a complete
classification of magnetic enantiomers. We term the magnetic
structures related by the operations of an SSG as
\textit{spin-group-indicated magnetic-order orientation enantiomers} (SMEs), whose associated
physical observables---such as chirality, electric polarization, magnetization,
and AHC---are also related. To systematically classify these SMEs relevant to collinear magnets, we focus on the 1,421 collinear SSGs and extend the crystallographic notion of Wyckoff positions~\cite{wyckoff1922analytical}
to the space of MOOs and tabulate the resulting Wyckoff MOOs for all
1,421 collinear SSGs. This complete tabulation reveals that 835 of these SSGs permit SMEs within a single Wyckoff MOO to exhibit contrasting scalar chiral responses. We further classify these chiral responses across the MOO space according to their wave-like characteristics, which provides a guideline for manipulating chirality via MOO reorientation. A systematic survey of MAGNDATA~\cite{Gallego2016} identifies 77 magnetic structures exhibiting chirality switching between the experimentally reported MOO and their SMEs. Finally, we use first-principles
calculations for \(\mathrm{Cr_2O_3}\) and \(\mathrm{CuFeS_2}\) to illustrate such
chirality switching between SMEs within our framework.

\definecolor{mooRuleGray}{HTML}{B0B0B0}

\providecommand{\mooClassRule}{\noalign{\vskip .4ex
  {\color{mooRuleGray}\hrule height .35pt}\vskip .65ex}}

\begin{table*}[!htbp]
\centering
\setlength{\tabcolsep}{3pt}
\renewcommand{\arraystretch}{1.10}
\caption{\textbf{The classification of Wyckoff MOOs for SSG 122.1.2.1.L.}
The column ``MPG of \(\hat{\mathbf n}\)'' lists the generators of the magnetic point group (MPG) of the MSG, representing operations that leave the MOO invariant. For brevity, the continuous \(SO(2)\) spin rotations around the collinear spin axis are omitted; thus, the listed generators are written as \(E\), \(\varTheta\), or \(C_{2\perp}\) multiplied by them, while their actual spin-space operations are these generators multiplied by \(SO(2)\). For instance, the \(\{E\parallel S_{4z}\}\) in \(G_a\) actually represents \(\{C_{4z}\parallel S_{4z}\}\), and the \(\{C_{2\perp}\parallel C_{2y}\}\) for \(G_e\) corresponds to \(\{C_{2y}\parallel C_{2y}\}\).
All orientations of each Wyckoff MOO are visualized in the spherical maps (faded points and dashed curves denote orientations lying on the back hemisphere). The irreducible MOO domain is defined as $\{\hat{\mathbf n}\mid n_z\ge0,\ n_x\ge n_y\ge0\}$. All listed orientations are understood to be normalized.
}
\label{tab:moo_wyckoff}

\normalfont\rmfamily\fontsize{8}{9.6}\selectfont
\begin{tabular*}{\linewidth}{@{\extracolsep{\fill}}cc >{\centering\arraybackslash}m{0.170\textwidth} >{\centering\arraybackslash}m{0.255\textwidth} >{\centering\arraybackslash}m{0.235\textwidth} >{\centering\arraybackslash}m{0.170\textwidth}@{}}
\toprule
Mult. & Letter & \shortstack{Representative\\orientation $\hat{\mathbf n}$} & MPG of $\hat{\mathbf n}$ & \shortstack{Orientations within\\the class} & \shortstack{Orientation locations\\in MOO space} \\
\midrule
2 & $a$ & $(0,0,1)$ &
$\begin{gathered}
G_a=\bigl\langle\{E\parallel S_{4z}^{-}\},\\
\{C_{2\perp}\parallel C_{2y}\}\bigr\rangle
\end{gathered}$ &
$(0,0,\pm1)$ & \includegraphics[width=1.80cm]{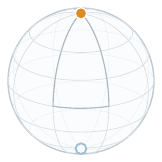} \\
\mooClassRule
4 & $b$ & $(1,0,0)$ &
$\begin{gathered}
G_b=\bigl\langle\{\varTheta\parallel C_{2y}\},\\
\{C_{2\perp}\varTheta\parallel C_{2z}\}\bigr\rangle
\end{gathered}$ &
$\begin{gathered} (\pm1,0,0),\\ (0,\pm1,0) \end{gathered}$ & \includegraphics[width=1.80cm]{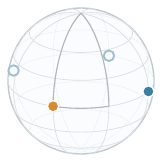} \\
\mooClassRule
4 & $c$ & $(1,1,0)$ &
$\begin{gathered}
G_c=\bigl\langle\{\varTheta\parallel\sigma_{db}\},\\
\{C_{2\perp}\varTheta\parallel C_{2z}\}\bigr\rangle
\end{gathered}$ &
$(\pm1,\pm1,0)$ & \includegraphics[width=1.80cm]{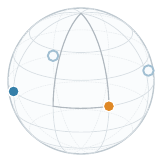} \\
\mooClassRule
8 & $d$ & $\begin{gathered}(n_x,n_y,0),\\ n_x>n_y>0\end{gathered}$ &
$G_d=\bigl\langle\{C_{2\perp}\varTheta\parallel C_{2z}\}\bigr\rangle$ &
$\begin{gathered}(\pm n_x,\pm n_y,0),\\(\pm n_y,\pm n_x,0)\end{gathered}$ & \includegraphics[width=1.80cm]{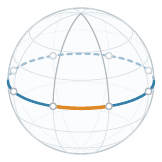} \\
\mooClassRule
8 & $e$ & $\begin{gathered}(n_x,0,n_z),\\ n_x,n_z>0\end{gathered}$ &
$G_e=\bigl\langle\{C_{2\perp}\parallel C_{2y}\}\bigr\rangle$ &
$\begin{gathered}(\pm n_x,0,\pm n_z),\\(0,\pm n_x,\pm n_z)\end{gathered}$ & \includegraphics[width=1.80cm]{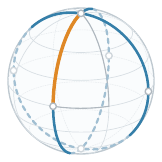} \\
\mooClassRule
8 & $f$ & $\begin{gathered}(n_x,n_x,n_z),\\ n_x,n_z>0\end{gathered}$ &
$G_f=\bigl\langle\{C_{2\perp}\varTheta\parallel\sigma_{db}\}\bigr\rangle$ &
$(\pm n_x,\pm n_x,\pm n_z)$ & \includegraphics[width=1.80cm]{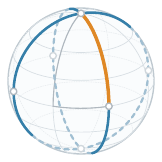} \\
\mooClassRule
16 & $g$ & $\begin{gathered}(n_x,n_y,n_z),\\ n_x>n_y>0,\\ n_z>0\end{gathered}$ &
$G_g=\bigl\{\{E\parallel E\}\bigr\}$ &
$\begin{gathered}(\pm n_x,\pm n_y,\pm n_z),\\(\pm n_y,\pm n_x,\pm n_z)\end{gathered}$ & \includegraphics[width=1.80cm]{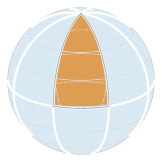} \\
\bottomrule
\end{tabular*}
\par\vspace{1.5pt}
\begingroup
\input{tables/legend.tex}
\endgroup
\end{table*}

\section{SSG-based classification of MOOs}

For a given commensurate magnetic structure, its SSG and MSG can be identified by determining the symmetry operations acting on the crystal lattice and magnetic moments in real and spin space, respectively. While the spin and spatial parts of an MSG operation are coupled through SOC, those of an SSG allow an additional orientational degree of freedom, $W\in O(3)$, which describes the collective reorientation of the magnetic order from the reference configuration associated with an enumerated SSG $G_s$. Specifying this relative orientation between spin and real space leads to the oriented SSG $G_s^W$~\cite{Liu2026Symmetry}. Denote an operation of $G_s$ by $g=\{S\parallel R|t\}$, where $S$ and $R$ denote the spin- and real-space point operations, respectively, and $t$ is the spatial translation. The corresponding oriented operation is $g^W=\{WSW^{-1}\parallel R|t\}\in G_s^W$. The corresponding MSG $G_m^W$ is a subgroup of $G_s^W$, retaining only those operations satisfying the spin--lattice locking condition $\det(S)WSW^{-1}=\det(R)R$~\cite{Liu2026Symmetry}.

To classify MOOs, we construct an auxiliary group $\tilde Q$ consisting of elements $Q=(Q_S,Q_R)=(\det(S)S,\det(R)R)$, acting on $W$ as $Q\circ W=Q_RWQ_S^{-1}$. For each subgroup $\tilde H\subseteq\tilde Q$, we seek orientations $W_{\tilde H}$ satisfying $Q\circ W_{\tilde H}=W_{\tilde H}$ with $\tilde H$ being the exact stabilizer. The left-coset decomposition
\(\tilde Q=\tilde H\cup\tilde\beta_1\tilde H\cup\tilde\beta_2\tilde H\cup\cdots\)
generates distinct symmetry-equivalent MOOs. Each left-coset representative $\tilde\beta_j$ maps $W_{\tilde H}$ to $W_{\tilde H'}=\tilde\beta_j\circ W_{\tilde H}$, whose stabilizer is $\tilde H'=\tilde\beta_j\tilde H\tilde\beta_j^{-1}$. The resulting orbit of equivalent MOOs is
$\{W_{\tilde H},
    \tilde\beta_1\circ W_{\tilde H},
    \tilde\beta_2\circ W_{\tilde H},\ldots\}.$
The electronic Hamiltonians and corresponding physical properties (such as AHC and electronic polarization) at these MOOs are related by the associated SSG operations.

For collinear magnets, the MOO is specified by the common spin axis $\hat{\boldsymbol n}$, and the auxiliary group $\tilde Q$ reduces to a finite group of the form $\pm\det(R)R$. A representative MOO $\hat{\boldsymbol n}_{\tilde H}$ with stabilizer $\tilde H$ satisfies
\begin{equation}
    Q\hat{\boldsymbol n}_{\tilde H}
    =\hat{\boldsymbol n}_{\tilde H},
    \qquad Q\in\tilde H.
    \label{eq:MOO_stabilizer}
\end{equation}
The corresponding orbit of equivalent MOOs is given by
\begin{equation}
    \{\hat{\boldsymbol n}_{\tilde H},
    \tilde\beta_1\hat{\boldsymbol n}_{\tilde H},
    \tilde\beta_2\hat{\boldsymbol n}_{\tilde H},\ldots\}.
    \label{eq:MOO_orbit}
\end{equation}
The magnetic structures associated with these equivalent MOOs form a set of SMEs, whose chiral responses may be identical or opposite depending on the SSG operations relating them.

By analogy with crystallographic Wyckoff positions~\cite{wyckoff1922analytical}, we introduce Wyckoff magnetic-order orientations (Wyckoff MOOs) to classify MOOs. Each Wyckoff MOO specifies a representative orientation (or a continuous range of orientations sharing the same stabilizer) and its equivalent orientations related by SSG operations, with the number of equivalent orientations defining its multiplicity. The detailed derivation of Wyckoff MOOs and their complete tabulation for all 1,421 collinear SSGs are provided in Supplementary Information S1 and S4.
Table~\ref{tab:moo_wyckoff} illustrates this classification for SSG 122.1.2.1.L. For \(2a\) Wyckoff MOO, the representative orientation \((0,0,1)\) and its symmetry partner \((0,0,-1)\) form an orbit of two orientations. For \(4b\), the representative \((1,0,0)\) generates four equivalent orientations, \((\pm1,0,0)\) and \((0,\pm1,0)\), as shown in Fig.~\ref{fig:magnetic enantiomer}b. These orientations are connected by symmetry operations of SSGs that involve spatial reflection, so the corresponding SMEs exhibit opposite chirality. For the general Wyckoff MOO \(16g\), the representative \((n_x,n_y,n_z)\) describes a generic MOO, which varies continuously within \(n_x>n_y>0\) and \(n_z>0\), and all orientations in this continuous space share the same MSG. Applying the SSG operations to \((n_x,n_y,n_z)\) generates an orbit of 16 equivalent orientations, \((\pm n_x,\pm n_y,\pm n_z)\) and \((\pm n_y,\pm n_x,\pm n_z)\).
The SSG symmetry thus partitions the MOO sphere into 16 symmetry-related regions with disjoint interiors. We refer to one such region (e.g., the outlined region on the sphere in Table~\ref{tab:moo_wyckoff}) as an irreducible MOO domain, within which distinct MOOs are not related by any SSG operation.
For each Wyckoff MOO listed in Table~\ref{tab:moo_wyckoff}, the MSG at a representative orientation determines the symmetry-allowed form of each macroscopic property, while the SSG operations connecting equivalent orientations dictate how these properties transform between the equivalent orientations. The specific tensorial forms of the chiral pseudoscalars, electric polarization, and magnetization among the Wyckoff MOOs are completely tabulated in the Supplementary Tables 1.3–1.10.

\begin{figure}[b]
  \centering
    \includegraphics[width=\columnwidth]{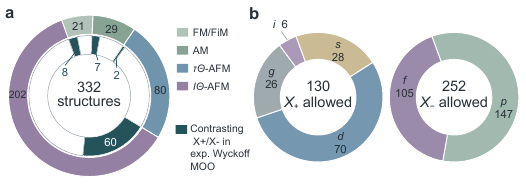}
\caption{\textbf{Material statistics for chirality textures of SMEs.}
\textbf{a,} The distribution of the 332 collinear magnetic structures allowing nonzero spin-group-indicated chirality, classified by their magnetic orders. The inner ring indicates whether a magnet permits \(X_+\) or \(X_-\) to take contrasting nonzero values at the experimentally reported MOO and its SMEs. Green denotes allowed switching and white denotes forbidden switching. Overall, 77 structures allow such chirality switching while 255 do not.
\textbf{b,} The chirality textures for the 130 structures allowing \(X_+\) (\(s, d, g, i\)) and the 252 allowing \(X_-\) (\(p, f\)). Note that the total exceeds 332 because 50 structures allow both \(X_+\) and \(X_-\) and are counted in both categories.}
 \label{fig:materials statistics}
\end{figure}

\begin{figure*}[t]
  \centering
  \includegraphics[width=1\textwidth]{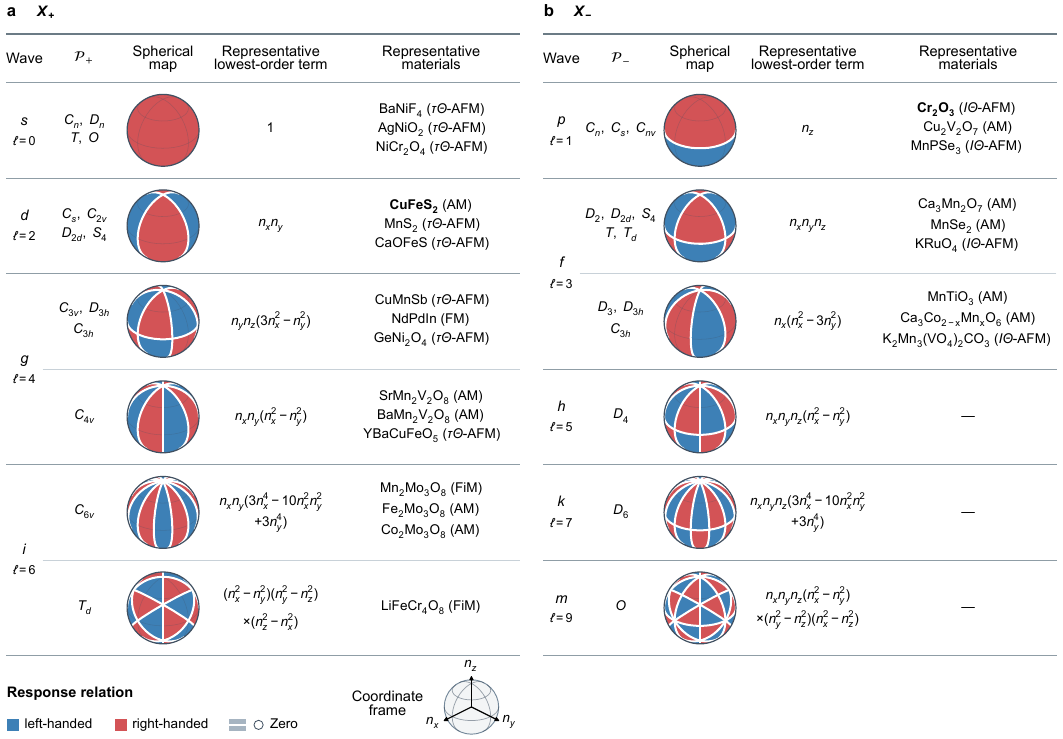}
\caption{\textbf{Spin-group classification of pseudoscalar chirality in MOO space.}
Classification of the time-reversal-even response
$X_+$ (\textbf{a}) and the time-reversal-odd response
$X_-$ (\textbf{b}).
The corresponding effective point groups,
$\mathcal P_+$ and $\mathcal P_-$, are grouped
by their lowest symmetry-allowed multipole order $\ell$.
In the $s$-wave row, $n=1,2,3,4,6$ for $C_n$
and $n=2,3,4,6$ for $D_n$;
in the $p$-wave row, $n=1,2,3,4,6$ for $C_n$
and $n=2,3,4,6$ for $C_{nv}$.
The representative lowest-order terms
and their corresponding visualization in spherical maps are shown.
By convention, blue and red denote left- and right-handed responses,
respectively, while white lines denote zeros of the
plotted terms.
Representative materials are listed in the last column,
with their magnetic types indicated in parentheses.
Boldface identifies the two materials investigated by
first-principles calculations.
Dashes indicate that no materials
in the screened database belong to the effective point group.}
\label{fig:Texture classification}
\end{figure*}

Based on the classification of Wyckoff MOOs, we assign the Wyckoff MOOs to the 962 collinear magnetic structures in MAGNDATA~\cite{Gallego2016} according to their experimentally reported MOOs and identify their SMEs (Supplementary Tables 1.11-1.14). Among these materials, 77 structures exhibit contrasting chiral responses for the magnet at the experimental MOO versus its SMEs, as shown in the inner ring of Fig.~\ref{fig:materials statistics}a. If the magnetic configuration with the experimentally reported orientation is an energy minimum, its symmetry-related SMEs are equally stable minima. Therefore, these 77 materials are highly promising for experimentally designing enantiomeric states along different MOOs to achieve chirality switching.

\section{Chirality textures of SMEs}

In direct analogy with the opposite handedness of conventional enantiomers, we ask whether these SMEs can exhibit contrasting chiral responses. The SSG operations that relate two SMEs also relate their macroscopic responses. Since translations do not enter the transformation laws for macroscopic response tensors~\cite{Nye1985}, it suffices to consider the associated spin point group (SPG). From the operations $\{S\parallel R\}$ in the nontrivial SPG, with $S=E$ or $\varTheta$, we define two effective point groups,
\(
\mathcal{P}_{+}=\{R\}\) and \(
\mathcal{P}_{-}=\{\det(S)R\}.
\)
Both the time-reversal-even pseudoscalar $X_{+}$ and the time-reversal-odd pseudoscalar $X_{-}$ acquire the spatial factor $\det (R)$. For $X_{-}$, there is an additional factor $\det (S)$, which equals $-1$ for $S=\varTheta$. Thus, $X_{+}$ and $X_{-}$ obey the same transformation law within their respective effective point groups,
\begin{equation}
X_{\pm}\!\left(\det(\widetilde{R})\,\widetilde{R}\,\hat{\mathbf{n}}\right)
= \det(\widetilde{R})\,X_{\pm}(\hat{\mathbf{n}}),
\qquad \widetilde{R}\in\mathcal{P}_{\pm}.
\label{eq:chirality_transformation}
\end{equation}
Here $\det$ denotes the determinant and
$\det(\widetilde{R})\,\widetilde{R}$ gives the action of
$\widetilde{R}$ on the axial vector $\hat{\mathbf n}$.
The spin-only operation $\{C_{2\perp}\varTheta\parallel E\}$ further fixes their parity under MOO reversal,
\begin{equation}
X_{\pm}(-\hat{\mathbf{n}})=\pm X_{\pm}(\hat{\mathbf{n}})
\label{eq:MOO_parity}
\end{equation}
Applying these
symmetry constraints to the 1,421 collinear SSGs, we find that 689 SSGs allow a nonzero $X_{+}$ and 652 SSGs allow a nonzero $X_{-}$, at least for MOOs in the general Wyckoff MOOs (see Supplementary Information S2.1 for the derivation).

To determine the chiral responses associated with \(\mathcal P_+\) and \(\mathcal P_-\), we start from the general Wyckoff MOO of each SSG. For a generic MOO \(\hat{\mathbf n}\), this orientation gives the set of symmetry-equivalent orientations \(\hat{\mathbf n}'\). The transformation laws in Eqs.~\eqref{eq:chirality_transformation} and \eqref{eq:MOO_parity} then determine whether the \(X_+\) and \(X_-\) responses at \(\hat{\mathbf n}'\) are identical or opposite relative to those at \(\hat{\mathbf n}\). These relations form a symmetry-constrained pattern across the MOO space, which we refer to as the chirality texture. We further classify these textures by their wave character: the 21 \(\mathcal P_+\) classes fall into \(s\)-, \(d\)-, \(g\)- and \(i\)-wave (Fig.~\ref{fig:Texture classification}a), and the 21 \(\mathcal P_-\) classes into \(p\)-, \(f\)-, \(h\)-, \(k\)- and \(m\)-wave (Fig.~\ref{fig:Texture classification}b). Using the method of invariants, the lowest-order multipolar expansion in \(\hat{\mathbf n}\) also reproduces our chirality textures inferred from the general Wyckoff MOOs (see the spherical maps and lowest-order terms in Fig.~\ref{fig:Texture classification}). Among the 689 collinear SSGs allowing a nonzero $X_+$, 262 exhibit $s$-wave textures without symmetry-enforced sign reversal, while the remaining 427 allow opposite $X_+$ between SMEs. For $X_-$, all 652 SSGs allowing a nonzero response permit sign reversal between SMEs owing to its odd parity under MOO reversal. With 244 SSGs allowing sign reversal of both responses, a total of 835 collinear SSGs permit chirality switching within a Wyckoff MOO.

\begin{figure*}[t]
\centering
\includegraphics[width=\textwidth]{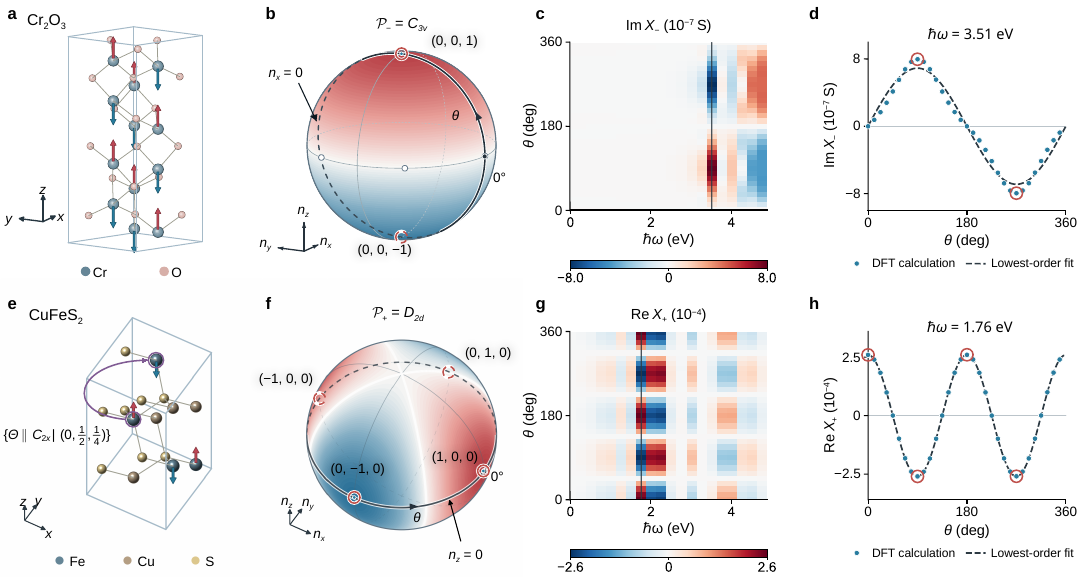}
\caption{\textbf{MOO-dependent chiral optical responses in \(\mathrm{Cr_2O_3}\) and \(\mathrm{CuFeS_2}\).}
\textbf{a}, \textbf{e}, Crystal and magnetic structures. The arrows denote the magnetic moments of Cr and Fe atoms. Experimentally, the magnetic moments align along the \(c\) axis, i.e., the \((0,0,1)\) direction.
\textbf{b}, \textbf{f}, Chirality textures of the time-odd pseudoscalar \(X_-\) for \(\mathcal P_- = C_{3v}\) in \(\mathrm{Cr_2O_3}\) (\textbf{b}) and the time-even pseudoscalar \(X_+\) for \(\mathcal P_+ = D_{2d}\) in \(\mathrm{CuFeS_2}\) (\textbf{f}) over the MOO space (red/blue for positive/negative). In \textbf{b}, the open circles mark the two symmetry-equivalent MOOs of the \(2a\) Wyckoff MOO of SSG 167.1.2.1.L; in \textbf{f}, they mark the four MOOs of the \(4b\) Wyckoff MOO of SSG 122.1.2.1.L. These orientations are also marked in \textbf{d} and \textbf{h}, respectively. The dashed curves indicate the calculated planes: \(n_x=0\) in \textbf{c} and \(n_z=0\) in \textbf{g}.
\textbf{c}, \textbf{g}, Calculated spectral dependence of the pseudoscalars versus photon energy \(\hbar\omega\) and MOO angle \(\theta\). The calculations reveal principal response peaks at \(3.51\) eV for \(\mathrm{Cr_2O_3}\) and \(1.76\) eV for \(\mathrm{CuFeS_2}\), whose angular profiles are plotted in \textbf{d} and \textbf{h}.
\textbf{d}, \textbf{h}, Angular dependence of the pseudoscalars at the response peaks \(\hbar\omega = 3.51\) eV (\textbf{d}) and \(1.76\) eV (\textbf{h}). The dots represent first-principles calculation results, and the dashed lines are the theoretical lowest-order terms from the invariant expansion, demonstrating the \(p\)-wave (\(\sin\theta\)) and \(d\)-wave (\(\cos 2\theta\)) textures, respectively.}
\label{fig:4}
\end{figure*}

Applying this classification to 962 experimentally reported collinear magnetic structures in MAGNDATA~\cite{Gallego2016}, we identify 332 structures whose SSGs host nonzero pseudoscalar chiral responses (Fig.~\ref{fig:materials statistics}a). These materials span all four classes of collinear magnets: 21 are ferro/ferrimagnets (FM/FiMs), 29 are altermagnets (AMs), 80 are \(\tau\varTheta\)-symmetric antiferromagnets (\(\tau\varTheta\)-AFMs, where \(\tau\) denotes a fractional translation), and 202 are \(I\varTheta\)-symmetric antiferromagnets (\(I\varTheta\)-AFMs, where \(I\) denotes spatial inversion). Among the 130 structures allowing \(X_+\), the chirality textures are classified into 28 \(s\)-wave, 70 \(d\)-wave, 26 \(g\)-wave and 6 \(i\)-wave, whereas the 252 structures allowing \(X_-\) split into 147 \(p\)-wave and 105 \(f\)-wave (Fig.~\ref{fig:materials statistics}b). Representative materials are listed in Fig.~\ref{fig:Texture classification}. Specifically, among the 77 materials where the magnet at the experimental MOO exhibits a contrasting response relative to its SMEs, 2 structures exhibit contrasting \(X_+\) responses, both with \(d\)-wave textures belonging to \(\tau\varTheta\)-AFM, while 75 structures exhibit contrasting \(X_-\) responses (all with \(p\)- or \(f\)-wave textures), comprising 8 FM/FiMs, 7 AMs, and 60 \(I\varTheta\)-AFMs. This materials catalog demonstrates a wide class of magnets for tunable chirality.

\section{Chirality switching within SMEs for \texorpdfstring{\(\mathrm{Cr_2O_3}\) and \(\mathrm{CuFeS_2}\)}{Cr2O3 and CuFeS2}}

We uncover two distinct mechanisms of chirality switching dictated by the classification of Wyckoff MOOs. We evaluate two optical pseudoscalars that directly probe the chiral responses of magnetic materials. The time-even pseudoscalar \(X_+ = \operatorname{Tr}(g)/3\) is the isotropic part of the gyration tensor \(g\)~\cite{AgranovichGinzburg1984,Urru2025Wannier}, describing natural optical rotation and circular dichroism~\cite{Ingersoll1940OpticalActivity,Ossikovski2021OpticalActivity}; the time-odd pseudoscalar \(X_- = \hat{n}_a \tilde{\alpha}_{ab} \hat{n}_b\) is derived from the traceless optical magnetoelectric tensor \(\tilde{\alpha}\)~\cite{Malashevich2010SpatialDispersion,Pozo2023SpatialDispersion}, contributing to gyrotropic birefringence and directional dichroism~\cite{Arima2008MagnetoelectricOptics,Takahashi2025Electromagnons} (see detailed derivation in Supplementary Information S3.2). These pseudoscalars bridge the symmetry classification and experimental optical probes of handedness.

In the \(I\varTheta\)-AFM \(\mathrm{Cr_2O_3}\) (SSG 167.1.2.1.L) [Fig.~\ref{fig:4}a], the \(I\varTheta\)-symmetry forbids \(X_+\) but allows a nonzero \(X_-\). Its experimentally reported MOO along \((0,0,1)\) (the \(c\) axis)~\cite{Brown2002Cr2O3} belongs to the \(2a\) Wyckoff MOO of SSG 167.1.2.1.L. Crucially, the time-reversed orientation \((0,0,-1)\) forms its SME partner. Because the magnetic structures at these two orientations are energetically degenerate, experimental domain selection (e.g., via magnetoelectric annealing~\cite{Kosub2017MERAM}) can directly select between these SME states, acting as a macroscopic chirality switch. Our calculations confirm this reversal of the \(X_-\) response between the two \(2a\) SMEs: at the response peak of \(3.51\,\mathrm{eV}\), reversing the MOO from \((0,0,1)\) to \((0,0,-1)\) flips \(\operatorname{Im}X_-\) from \(+0.80\) to \(-0.80\,\mu\mathrm S\) [Fig.~\ref{fig:4}d]. The magnitude is comparable to that inferred from the antiferromagnet $\mathrm{Pb(TiO)Cu_4(PO_4)_4}$
(about $0.26\,\mu\mathrm{S}$)~\cite{Kimura2020QuadrupoleDomains}.
The DFT results show a slight deviation from the lowest-order multipolar expansion obtained from the method of invariants, as it is material-dependent and its truncation order is ambiguous. However, the strict chirality reversal between the two SMEs is a guaranteed feature of the \(p\)-wave chirality texture dictated by the \(\mathcal P_- = C_{3v}\) class [Fig.~\ref{fig:4}b].

The other example in altermagnet \(\mathrm{CuFeS_2}\) (SSG 122.1.2.1.L) [Fig.~\ref{fig:4}e] reveals a more subtle role for the classification of Wyckoff MOOs in chirality engineering. Here, the experimentally observed MOO along \((0,0,1)\)~\cite{Donnay1958CuFeS2} also resides in the \(2a\) class for SSG 122.1.2.1.L (Table~\ref{tab:moo_wyckoff}), yet the high symmetry strictly forbids both \(X_+\) and \(X_-\), rendering it optically silent to both pseudoscalars. The classification of Wyckoff MOOs for SSG 122.1.2.1.L, however, reveals an escape route: reorienting the MOO to the $x$ or $y$ axis shifts the system into the 4b class, activating a finite \(X_+\). Within this class, the \(x\)- and \(y\)-oriented states are connected by the SSG operation \(\{\varTheta\parallel\sigma_{db}\}\) (Fig.~\ref{fig:magnetic enantiomer}b), and their \(X_+\) must reverse sign, manifesting as the characteristic \(d\)-wave texture of the \(\mathcal P_+ = D_{2d}\) class [Fig.~\ref{fig:4}f]. At the response peak of \(1.76\,\mathrm{eV}\), the angular profile of \(\operatorname{Re}X_+\) closely follows the lowest-order \(\cos 2\theta\) dependence, peaking at \(+2.60\times 10^{-4}\) along \((1,0,0)\) and \(-2.60\times 10^{-4}\) along \((0,1,0)\) [Fig.~\ref{fig:4}h]. This robust chiral response rivals that of classical structural chiral materials such as Te~\cite{Ades1975}. Thus, tilting the MOO from the \(2a\) to the \(4b\) class activates the optical chirality, and a subsequent \(90^\circ\) rotation of the MOOs within the \(n_z=0\) plane switches its chirality within SMEs.

\section{Discussion and outlook}
In this work, we establish a spin-group-based theoretical framework for a new type of enantiomers, which we term SMEs. The key to identifying such enantiomeric pairs is the concept of Wyckoff MOOs, which extends the crystallographic Wyckoff positions to the space of MOOs. We tabulate the Wyckoff MOOs for 1421 collinear SSGs and identify 835 SSGs that allow SMEs within a single Wyckoff MOO to exhibit contrasting scalar chiral responses. We further classify time-reversal-even and time-reversal-odd pseudoscalar responses into 21 symmetry classes each, characterized by distinct chirality textures in MOO space. We apply this classification to the MAGNDATA database and identify 77 structures exhibiting chirality switching between the experimentally reported MOO and the corresponding SME. First-principles calculations for \(\mathrm{Cr_2O_3}\) and \(\mathrm{CuFeS_2}\) predict appreciable and tunable chiral optical responses, showing that the chirality of these materials can be reversed by switching the MOO between SMEs.

The ease of manipulating MOOs provides two distinct experimental pathways to realize MOO enantiomers. First, the MOO can be reoriented within a single sample via external fields (e.g., magnetic field, strain, or current)~\cite{Song2018,Baltz2018,DalDin2024}, as the relatively weak energy barrier is governed by magnetocrystalline anisotropy. Second, owing to the identical lattice and energetic degeneracy of different MOO states, distinct enantiomeric domains can be directly formed during crystal growth or magnetic ordering by controlling the cooling path~\cite{Hayashida2022} or applying a weak symmetry-breaking field~\cite{Privitera2026}. Both routes bypass the complexities of rearranging atomic positions~\cite{Zeng2026Piezochiral} or synthesizing single-handed crystals, making SMEs highly accessible for chiral response engineering.

The same MOO classification can also be obtained from the type-II (grey) MSG of the paramagnetic phase, whose spatial operations act on magnetic moments as axial vectors in the presence of SOC. However, some of these operations may alter the magnetic pattern (e.g., by mapping a site with a finite magnetic moment to one with zero moment)~\cite{PerezMato2015}. To classify MOO reorientations alone, one must retain only those operations that preserve the magnetic pattern and moment magnitudes. The SSG of the magnetic state directly identifies these operations~\cite{Xiao2024,Chen2024,Jiang2024}, motivating our SSG-based approach. We discuss the distinction between the SG- and SSG-based approaches in detail (Supplementary Information S1.5) and confirm the SSG-based predictions through first-principles calculations for CaOFeS and MnS$_2$ (Supplementary Information S3.3).

While our work has focused on chirality, SMEs relate to a more general class of properties. In fact, they describe a broad category of enantiomeric pairs whose macroscopic responses are linked by spin-group symmetries. Other physical quantities, such as electric polarization, the anomalous Hall effect, and magnetization, are also connected between SMEs, and we provide a complete analysis of their symmetry relations (Supplementary Information S4). Moreover, although the present classification is based on collinear SSGs, the same strategy can be extended to classify SMEs in coplanar and noncoplanar SSGs, thereby opening a broader route to identify SMEs beyond the collinear regime.

\bibliography{references}

\section{\label{sec:data}DATA AVAILABILITY}
There are no publicly available research data or software supporting this manuscript. Requests for further information or data should be sent to the authors.

\section{Acknowledgments}
This paper was supported by the National Natural Science Foundation of China (NSFC) under Grant Nos. 12188101 and 12322404; the National Key R\&D Program of China (Grant Nos. 2025YFA1411301 and 2022YFA1403601); Innovation Program for Quantum Science and Technology (Grant No. 2021ZD0301902), Quantum Science and Technology-National Science and Technology Major Project (Grant No. 2024ZD0300101); Fundamental and Interdisciplinary Disciplines Breakthrough Plan of the Ministry of Education of China (JYB2025XDXM411); the Fundamental Research Funds for the Central Universities (KG202501); the Natural Science Foundation of Jiangsu Province (Grant Nos. BK20233001 and BK20243011); and the Basic Research Program of Jiangsu (Grant No. BK20253054). X.W. also acknowledges support from the Tencent Foundation through the XPLORER PRIZE and the New Cornerstone Science Foundation.

\section{Author contributions}

F.T. conceived and supervised the project.
F.T. and Z.Y. developed the method for classifying magnetic-order
orientations based on spin-group symmetries.
Z.Y. computed and tabulated all the group-theoretical results
and carried out the symmetry-guided classification of collinear
magnetic structures in MAGNDATA.
M.C. performed the first-principles calculations.
All authors contributed to the writing of the manuscript.

\end{document}


\suptitle

\tableofcontents
\clearpage

\SMtables{1}
\section*{S1 Spin-group classification of Wyckoff magnetic-order orientations}
\addcontentsline{toc}{section}{S1 Spin-group classification of Wyckoff magnetic-order orientations}

\subsection*{S1.1 Spin-group constraints on spin-orbit coupled Hamiltonian}
\addcontentsline{toc}{subsection}{S1.1 Spin-group constraints on spin-orbit coupled Hamiltonian}
In the following, we start from the  mean-field Hamiltonian without spin-orbit coupling (SOC) in the paramagnetic phase:
\begin{equation*}
	\mathcal{H}_{\mathrm{lat}}
	=
	\frac{p^2}{2m}
	+
	V(\bm{r}),
\end{equation*}
where $\frac{p^2}{2m}$  and $V(\bm{r})$ denote the kinetic-energy and the periodic crystal potential, respectively, and demonstrate that the symmetry is gradually lowered from a space-group symmetry to a spin space-group symmetry by magnetic-order and then to the magnetic space-group symmetry with finite SOC according to magnetic-order orientation (MOO).  The spatial symmetry of the paramagnetic crystal is described by its space-group $G_0$, whose element can be written as $g_0=\{R_0|\bm{t}_0\}$ in the Seitz notation, where $R_0$ represents the point-group operation and $\bm{t}_0$ is the associated translation vector. The position vector transforms as $g_0\bm{r}=R_0\bm{r}+\bm{t}_0$, or $U_{g_0}\bm{r}U_{g_0}^{-1}= R_0^{-1}(\bm{r}-\bm{t}_0)$ defined in the Hilbert space. Since $U_{g_0}\bm{p}U_{g_0}^{-1}= R_0^{-1}\bm{p}$,
\begin{equation*}
   U_{g_0}\mathcal{H}_{\mathrm{lat}}U_{g_0}^{-1}=\frac{p^2}{2m}+V\left[
        R_0^{-1}(\bm{r}-\bm{t}_0)
    \right]
    =
   \mathcal{H}_{\mathrm{lat}},
\end{equation*}
where $V(\bm{r})=V\left[
R_0^{-1}(\bm{r}-\bm{t}_0)
\right]$ is assumed. Since the $\mathcal{H}_{\mathrm{lat}}$ is spin-independent in the absence of SOC, it is invariant under any spin-space transformation and we  can write the space-group operation $g_0$ in the following form:

\begin{equation*}
    g_0=\{S_0\parallel R_0|\bm{t}_0\},
    \qquad
    S_0,R_0\in O(3),
\end{equation*}
where $S_0$ denotes the point operation in the spin space and both $R_0$ and $S_0$ can be expressed as an $O(3)$ matrix in a global Cartesian coordinate system.   In particular, when $R_0=I$, the spatial inversion, it is represented by $-I_0$ ($I_0$ denotes $3\times3$ identity matrix), whereas the time-reversal operation $S_0=\Theta$ can be expressed in the spin-space and is represented by $-I_0$. It is worth pointing out that the determinant of $S_0$ $\det(S_0)$ can be $\pm1$. For $\det(S_0)=-1$, the spin-space operation can be decomposed as $	S_0=S_0'\Theta$
where $S_0'\in SO(3)$ represents a proper spin-space rotation.

Next, we introduce a magnetic-order by adding an exchange-field term to the Hamiltonian, yielding

\begin{equation*}
\mathcal{H}_s
    =
    \mathcal{H}_{\mathrm{lat}}
    -
    \alpha\bm{M}(\bm{r})\cdot\bm{\sigma}
    =
    \mathcal{H}_{\mathrm{lat}}
    -
    \alpha M_j(\bm{r})\sigma_j.
\end{equation*}

where $\bm{M}(\bm{r})$ denotes the spatially dependent magnetic-order vector, $\alpha$ is the exchange-field coupling constant, and $\sigma_j,j=x,y,z$ denotes the Pauli matrix. Repeated Cartesian indices are summed over $x,y,z$.
Under $g_0=\{S_0\parallel R_0|\bm{t}_0\}\in G_0$, the Pauli matrices transform as

\begin{equation*}
    U_{g_0}\sigma_jU_{g_0}^{-1}
    =
    (S_0)_{j'j}\sigma_{j'},
\end{equation*}

and consequently, the exchange-field term transforms according to

\begin{equation*}
    U_{g_0}
    \left[M_j(\bm{r})\sigma_j\right]
    U_{g_0}^{\dagger} \\
    =
    M_j\left[
        R_0^{-1}(\bm{r}-\bm{t}_0)
    \right](S_0)_{j'j}\sigma_{j'}.
\end{equation*}

Then, in order for $\mathcal{H}_s$ to be invariant under the operation $g_0$, namely, $U_{g_0}\mathcal{H}_sU_{g_0}^{-1}=\mathcal{H}_s$,
\begin{equation}
    (S_0)_{j'j}
    M_j\left[
        R_0^{-1}(\bm{r}-\bm{t}_0)
    \right]
    =
    M_{j'}(\bm{r})\label{S0onM}
\end{equation}

should be  satisfied, and all such operations $g_0$ then constitute the spin-space group $G_s$ of the magnetic Hamiltonian $H_s$:
\begin{equation*}
	U_g\mathcal{H}_sU_g^{\dagger}=\mathcal{H}_s, g\in G_s.
\end{equation*}

For $g=\{S\parallel R|\bm{t}\}\in G_s$, Eq. \ref{S0onM} is then
\begin{equation*}
 S\bm{M}(R^{-1}(\bm r-\bm t))=\bm{M}.
\end{equation*}

\paragraph{Magnetic-order orientation.}
A reorientation of the magnetic-order, namely the synchronous rotation or rotoinversion  would not alter the group structure of the spin space-group. Denote the reoriented magnetic order as $\bm{M}^W(\bm{r})$, which can be represented as

\begin{equation}
    M_j^W(\bm{r})
    =
    W_{jj'}M_{j'}(\bm{r})=W\bm{M}(\bm{r}),\label{WM}
\end{equation}

where $ W\in O(3)$ denotes a synchronous rotation in all of the local magnetic moments of the magnetic-order. The corresponding mean-field Hamiltonian $\mathcal{H}_s^W$ then becomes

\begin{equation}
    \mathcal{H}_s^W
    =
    \mathcal{H}_{\mathrm{lat}}
    -
    \alpha W_{jj'}M_{j'}(\bm{r})\sigma_j.\label{HsW}
\end{equation}

For $g=\{S\parallel R|\bm{t}\}\in G_s$, leaving the original magnetic-order invariant, the re-oriented operation then becomes $g_W= \{W\parallel E\}g \{W\parallel E\}^{-1}=\{WSW^{-1}\parallel R|\bm{t}\}$, which leaves the re-oriented magnetic-order invariant since
\begin{equation*}
(WSW^{-1})_{jj'}  W_{j'j''}M_{j''}(R^{-1}(\bm r-{\bm t}))=W_{jj''}M_{j''}(\bm r).
\end{equation*}

Hence, the reoriented Hamiltonian Eq. \ref{HsW} remains invariant under $g_W$:
\begin{equation*}
	U_{g_W}\mathcal{H}_s^WU_{g_W}^{\dagger}
	=
	\mathcal{H}_s^W,
\end{equation*}

and the spin space-group for $H_s^W$ becomes

\begin{equation}
    G_s^W
    =
    \{W\parallel E\}G_s
    \{W\parallel E\}^{-1}.\label{WWW}
\end{equation}

Apparently,  $G_s^W\cong G_s$. Hereafter, we explicitly show the re-orientation matrix $W$ in the magnetic-order as $\bm{M}^W$. Furthermore, we start from a spin space-group $G_s$ with a fixed orientation in which $R, S$ of the real-space and spin-space point operations in its elements are expressed in a fixed global Cartesian coordinate system. $G_s$ might be enumerated by group-theory prior to any realistic materials investigation.  We put a superscript $W$ to denote the orientation, and the oriented operation and spin space-group are   $g^W$ and $G_s^W$, respectively with  $G_s^{W=I_0}$ denoting the original spin space-group.

Next, we consider the SOC effect, and upon including SOC, the Hamiltonian becomes

\begin{equation*}
    \mathcal{H}_m[M_j^W(\bm r)]
    =
    \mathcal{H}_s[M_j^W(\bm r)]+\lambda\bm{L}\cdot\bm{\sigma},
\end{equation*}

where $\lambda$ denotes the SOC strength and  $\bm{L}=\nabla V\times\bm{p}$ denotes the orbital angular-momentum operator satisfying that,

\begin{equation*}
	U_{g^W}L_jU_{g^W}^{\dagger}
	=
	\det(WSW^{-1})\det(R)R_{j'j}L_{j'}=	\det(S)\det(R)R_{j'j}L_{j'},
\end{equation*}
where $\det(WSW^{-1})=\det(S)$ has been applied.
Under $g^W=\{WSW^{-1}\parallel R|\bm{t}\}\in G^W_s$, the SOC term $\lambda\bm{L}\cdot\bm{\sigma}$  transforms as follows,

\begin{equation*}
U_{g^W}(\lambda L_j\sigma_j)U_{g^W}^{-1}\\
   =
    \lambda\det(WSW^{-1})\det(R)
    \left(R_{j_1'j_1}L_{j_1'}\right)
    \left((WSW^{-1})_{j_2'j_2}\sigma_{j_2'}\right).
\end{equation*}

 We  then introduce a new spin vector $\bm{s}$:

\begin{equation}\label{s}
    s_j=P_{jj'}\sigma_{j'},
    \qquad
    P=\det(WSW^{-1})\det(R)R(WSW^{-1})^{-1}=\det(S)\det(R)RWS^{-1}W^{-1}.
\end{equation}

With this definition, the transformed SOC term becomes

\begin{equation*}
\begin{aligned}
   &U_{g^W}(\lambda L_j\sigma_j)U_{g^W}^{-1}=
    \lambda\bm{L}\cdot\bm{s}.
\end{aligned}
\end{equation*}

Correspondingly,  the exchange-field term, invariant under $g^W$, can be expressed by the new spin vectors $\bm{s}$ as $\alpha [P_{jj'}M^W_{j'}(\bm{r})]s_j$,
and then we have:
\begin{equation}\label{PM}
U_{g^W}[\mathcal{H}_{\mathrm{lat}}
-
\alpha\bm{M}^W(\bm{r})\cdot\bm{\sigma}+\lambda\bm{L}\cdot\bm{\sigma}]U_{g^W}^{-1}=\mathcal{H}_{\mathrm{lat}}
-
\alpha [P_{jj'}M^W_{j'}(\bm{r})]s_j+\lambda\bm{L}\cdot\bm{s}.
\end{equation}
Eq. \ref{PM} indicates that the eigenstates of $\mathcal{H}_m[P_{jj'}M^W_{j'}(\bm r)]$ and  $\mathcal{H}_m[M_j(\bm r)]$ are related by $U_{g^W}$ up to a modified spin operator as in Eq. \ref{s}.  Hence, the symmetry lowering caused by SOC can be describe by $P$ as a reorientation of the magnetic-order from $\bm{M}^W$ to $P\bm{M}^W=\det(S)\det(R)RWS^{-1}\bm{M}$.  The spin space-group operations satisfying $P=I_0$ (by which $\vec{s}=\vec{\sigma}$) constitute the magnetic space-group $G^W_m\subseteq G^W_s$. The condition $P=I_0$ is equivalent to
\begin{equation}\label{SR}
    \det(S)WSW^{-1}=\det(R)R,
\end{equation}
demonstrating the locking of spin and real space operations in $G^W_m$, and the full SOC-coupled Hamiltonian then remains invariant: $U_{g^W}\mathcal{H}_mU_{g^W}^{-1}=\mathcal{H}_m$.

On the other hand, $P\neq I_0$ would give rise to another orientation:
\begin{equation}
W'=PW=\det(WSW^{-1})\det(R)RWS^{-1}.\label{PneI0}
\end{equation}
The corresponding spin space-group operation $g^W$ then cannot leave $\mathcal{H}_m$ invariant but re-orient the magnetic-order from $W$ to $W'$ noting that the spin vector for $W'$ is $\bm{s}=P\bm\sigma=W'W^{-1}\bm\sigma$.
\subsection*{S1.2 Systematic classification of magnetic order orientations based on spin groups}
\addcontentsline{toc}{subsection}{S1.2 Systematic classification of magnetic order orientations based on spin groups}
Practically, a concrete magnetic material owns a spin space-group symmetry with a specific orientation $W$, which then determines the magnetic space-group symmetry.     For $g^W$ to be an element of the magnetic space-group $G_m^W$, the SOC locking condition derived in Eq. \ref{SR} can be written in the following form:
\begin{equation}
 \det(S) \det(R)RWS^{-1}=W,
    \qquad W\in O(3).
\label{eq:moo_locking_condition}
\end{equation}

On the other hand, by Eq. \ref{PneI0}, the operation not satisfying Eq. \ref{eq:moo_locking_condition}, $g'=\{S'\parallel R'|\bm{t}'\}\in G_s$,  gives rises to another MOO:

\begin{equation}
	W'=\det(S')\det(R')R'W{S'}^{-1}\ne W.\label{W'}
\end{equation}
Eqs. \ref{eq:moo_locking_condition} and \ref{W'} indicate that we can start from the original spin space-group $G_s$ and perform a complete classification of MOOs. Especially, equivalent MOOs that are related by $G_s$ as described by Eq. \ref{W'} can be categorized, as we will detail below.

By $G_s$, we can find the subgroup $H_s\subseteq G_s$ for a specific $W$, containing elements that satisfying Eq. \ref{eq:moo_locking_condition}. The corresponding magnetic space-group can be found by  $G_m^W=H_s^W=\{W\parallel E\}H_s \{W\parallel E\}^{-1}$.

On the other hand, for $W'$, $H'_s=g' H_s {g'}^{-1}$ contains elements in $G_s$ that satisfying Eq. \ref{eq:moo_locking_condition} for $W'$:

Take an operation in $H_s$: $g=\{S\parallel R|\bm{t}\}$ satisfying Eq. \ref{eq:moo_locking_condition} for $W$, namely,
\begin{equation*}
\det(S)\det(R)RWS^{-1}
=W,
\end{equation*}

 and $g'g{g'}^{-1}=\{S'S{S'}^{-1}\parallel R'R{R'}^{-1},R'\bm{t}+\bm{t}'-R'R{R'}^{-1}\bm{t}'\} \in H'_s$, satisfies Eq. \ref{eq:moo_locking_condition} for $W'$:
\begin{equation*}
\det(S'S{S'}^{-1})\det(R'R{R'}^{-1})R'R{R'}^{-1}W'(S'S{S'}^{-1})^{-1}
=W'.
\end{equation*}
It is worth pointing out that the actual spin space-operation is $g'^W=\{WS'W^{-1}\parallel R'|\bm{t}'\}$, which transforms the MOO from $W$ to $W'$. The magnetic space-group for $W'$ can be found by $G_m^{W'}={H'_s}^{W'}=\{W'\parallel E\}H'_s \{W'\parallel E\}^{-1}=(W'W^{-1})g'^WG_m^W{g'^W}^{-1}(W'W^{-1})^{-1}$.

Inspired by the above observation, we introduce an auxiliary group $\widetilde{\mathcal Q}$ constructed from the spin space-group operations to systematically classify the magnetic-order orientations:
\begin{equation}
    \widetilde{\mathcal Q}
    =
    \left\{
    \big(\det(S)S,\det(R)R\big)
    \,\middle|\,
    g=\{S\parallel R|\bm{t}\}\in G_s
    \right\},
\end{equation}
where  only  the point operations $S, R$ are used.
The group multiplication for $\widetilde{\mathcal{Q}}$ is defined as:
\begin{equation*}
	Q_1Q_2=(Q_{1,S}Q_{2,S},Q_{1,R}Q_{2,R})\in \widetilde{\mathcal{Q}}, Q_1=(Q_{1,S},Q_{1,R}),Q_2=(Q_{2,S},Q_{2,R})\in \widetilde{\mathcal Q}.
\end{equation*}
From $Q\in \widetilde{Q}$, the original spin space-group operation can be found:
\begin{equation}
	Q=(Q_S,Q_R)\longrightarrow g_Q=\{S\parallel R|\bm{t}\}, \det(S)S=Q_S, \det(R)R=Q_R\label{fromQ}.
\end{equation}
For an element
$Q=(Q_S,Q_R)$, we further introduce a linear action on the magnetic-order orientation $W$:
\begin{equation}
    Q\circ W
    \equiv
    Q_RWQ_S^T.
\end{equation}

Under this group action, the condition in Eq. \ref{eq:moo_locking_condition} becomes

\begin{equation*}
    Q\circ W=W.
\end{equation*}

Then the elements that leave $W$ invariant form its stabilizer subgroup:

\begin{equation}
    \widetilde H_W
    =
    \left\{
    Q\in\widetilde{\mathcal Q}
    \,\middle|\,
    Q\circ W=W
    \right\}.
\end{equation}
From $\widetilde{H}_W$, one can find the original operations in the spin space-group by Eq. \ref{fromQ}, and then the magnetic space-group corresponding to $W$, $G_m^W$.
Decompose the auxiliary group into left cosets by $\widetilde H_W$ to find the orbits:
\begin{equation*}
    \widetilde{\mathcal Q}
    =
    \widetilde H_W
    \cup
    \widetilde\beta_1\widetilde H_W
    \cup
    \widetilde\beta_2\widetilde H_W
    \cup\cdots.
\end{equation*}

\begin{figure}[!b]
\centering
\includegraphics[width=\textwidth]{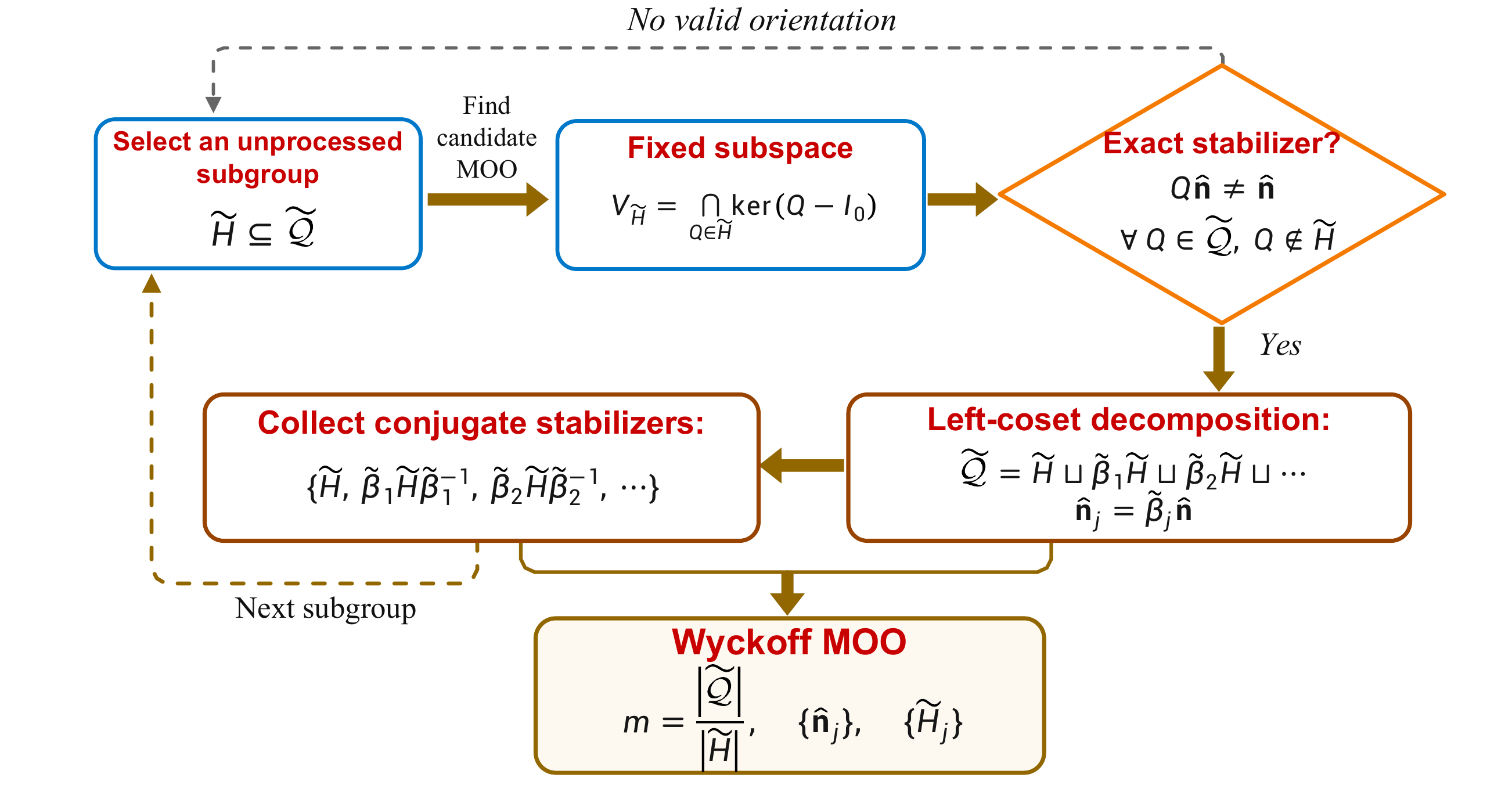}
\caption{\textbf{Flowchart of the classification of Wyckoff MOOs.}
For each unprocessed subgroup \(\widetilde{H}\) of the auxiliary group
\(\widetilde{\mathcal{Q}}\), we determine its common fixed subspace
\(V_{\widetilde{H}}\) and identify candidate MOOs \(\hat{\mathbf{n}}\).
We then examine whether \(\widetilde{H}\) is the exact stabilizer of
a candidate MOO, i.e., the largest subgroup leaving the MOO invariant.
This requires \(Q\hat{\mathbf{n}}\neq\hat{\mathbf{n}}\) for all
\(Q\in\widetilde{\mathcal{Q}}\) with \(Q\notin\widetilde{H}\).
If no candidate MOO satisfies this condition, we proceed to the next
unprocessed subgroup. Otherwise, \(\widetilde{H}\) is the full
stabilizer of the solutions \(\mathbf{n}\), which belong to a single Wyckoff
MOO type. We then decompose \(\widetilde{\mathcal{Q}}\) into left
cosets of \(\widetilde{H}\), whose representatives
\(\widetilde{\beta}_j\) generate the equivalent orientations
\(\hat{\mathbf{n}}_j=\widetilde{\beta}_j\hat{\mathbf{n}}\).
The stabilizer of each equivalent orientation is given by
\(\widetilde{H}_j=\widetilde{\beta}_j\widetilde{H}
\widetilde{\beta}_j^{-1}\).
Each Wyckoff MOO is characterized by its multiplicity
\(m=|\widetilde{\mathcal{Q}}|/|\widetilde{H}|\),
equivalent orientations \(\{\hat{\mathbf{n}}_j\}\),
and corresponding stabilizers \(\{\widetilde{H}_j\}\).
We then repeat the procedure for the remaining subgroups, skipping
\(\widetilde{H}\) and all its conjugate subgroups already collected.}
\label{fig:flowchat}
\end{figure}

The representative  $\widetilde\beta_j=(\widetilde{\beta}_{j,S},\widetilde{\beta}_{j,R}),j>0$ generates a symmetry-related different orientation:

\begin{equation}
    W'
    =
    \widetilde\beta_j\circ W.
\end{equation}

On the other hand, the stabilizer subgroup associated with $W'$  is related by the conjugation:
\begin{equation}
    \widetilde H_{W'}
    =
    \widetilde\beta_j\widetilde H_W
    \widetilde\beta_j^{-1}.
\end{equation}

For a complete classification on MOOs based on $G_s$, we can find all possible subgroups of $\widetilde{\mathcal{Q}}$, and for each subgroup $\widetilde{H}\subseteq\widetilde{\mathcal Q}$, we can find the solution $W_{\widetilde{H}}\in O(3)$ which satisfies $Q\circ W_{\widetilde{H}}=W_{\widetilde{H}}, \forall Q\in\widetilde{H}$, and then find all the related MOOs:

\begin{equation*}
	\{W_{\widetilde{H}}, \widetilde{\beta}_1\circ W_{\widetilde{H}}, \widetilde{\beta}_2\circ W_{\widetilde{H}},\ldots\}
\end{equation*}

 where $\widetilde{\beta}_j$ can be found by:
\begin{equation*}
	\widetilde{\mathcal Q}
	=
	\widetilde H
	\cup
	\widetilde\beta_1\widetilde H
	\cup
	\widetilde\beta_2\widetilde H
	\cup\cdots.
\end{equation*}

The complete classification procedure for Wyckoff MOOs is illustrated in Fig.~\ref{fig:flowchat}.

\paragraph{Simplified classification scheme for collinear spin-space groups.}
For collinear magnets, the collinear spin space-groups have been exhaustively enumerated (1421 in total), the magnetic-order orientation classification can be simplified by considering the direction of the common magnetic axis $\moo$. We first assume that the magnetic axis of the given collinear spin space-group is along the $z$ axis, i.e., $(001)$ in the global Cartesian coordinate system. The spin space operation $S$ can be $C_z(\phi), \Theta C_z(\phi),  C_{2\perp},  C_{2\perp}\Theta$ as represented by $O(3)$ matrices in the following:

\begin{equation*}
    C_z(\phi)=
    \begin{pmatrix}
    \cos\phi&-\sin\phi&0\\
    \sin\phi&\cos\phi&0\\
    0&0&1
    \end{pmatrix},
\end{equation*}

\begin{equation*}
    \Theta C_z(\phi)=-C_z(\phi),
\end{equation*}

and

\begin{equation*}
    C_{2\perp}=C_{2x}C_z(\phi)=
    \begin{pmatrix}
    \cos\phi&-\sin\phi&0\\
    -\sin\phi&-\cos\phi&0\\
    0&0&-1
    \end{pmatrix},
\end{equation*}

\begin{equation*}
   C_{2\perp}\Theta
    =
    -C_{2\perp},
\end{equation*}

where $C_{2\perp}$ denotes a 2-fold rotation perpendicular $(0,0,1)$.
Write the magnetic-order orientation matrix in terms of its three column vectors:

\begin{equation*}
    W=
    \left(
    \bm W_1\quad
    \bm W_2\quad
    \bm W_3
    \right),
\end{equation*}
where $\bm W_3=\moo$.  The oriented spin space operation $g_s^W=\{W\parallel E\}g\{W\parallel E\}^{-1}$ can be found:
\begin{equation*}
\begin{aligned}
&(C_z(\phi))^W=C_{\moo}(\phi),\\
&(\Theta C_z(\phi))^W=\Theta C_{\moo}(\phi),\\
&(C_{2x}C_z(\phi))^W=C_{2\perp},\\
&(C_{2x}\Theta C_z(\phi))^W=C_{2\perp}\Theta,
\end{aligned}
\end{equation*}
where $C_{2\perp}$ means the 2-fold rotation around an axis perpendicular with $\moo$.
It is straightforward to see that the spin-only operation $\{C_{2x}\Theta\parallel E\}$ cannot be an MSG operation, since Eq. \ref{eq:moo_locking_condition} becomes:
\begin{equation*}
	-W=W\left(\begin{array}{ccc}-1&0&0\\0&1&0\\0&0&1\end{array}\right),
\end{equation*}
which has no solution for $W\in O(3)$.
Combining  Eq. \ref{eq:moo_locking_condition}, we obtain:
\begin{equation}
    S_{11}\bm W_1+S_{21}\bm W_2
    =
    \det(S)\det(R)R\bm W_1,\label{W1}
\end{equation}

\begin{equation}
    S_{12}\bm W_1+S_{22}\bm W_2
    =
    \det(S)\det(R)R\bm W_2,\label{W2}
\end{equation}

and

\begin{equation}
    S_{33}\bm W_3
    =
    \det(S)\det(R)R\bm W_3.\label{W3}
\end{equation}
Note that $S_{33}=\pm1$, then Eq. \ref{W3} implies that $\det(R)R$ either preserves or reverses $\moo$: $\det(R)R$ is either a rotation around $\moo$ or a 2-fold rotation perpendicular to $\moo$. Furthermore, once Eq. \ref{W3} is satisfied, Eqs. \ref{W1} and \ref{W2} can be satisfied (choosing suitable value of $\phi$), and vice versa. Hence,  the auxiliary group can be constructed in a simplified form:
\begin{equation}
    \widetilde{\mathcal{Q}}=\{Q=\pm\det(R)R\},
\end{equation}
where $\pm$ stems from $S_{33}\det(S)$ which can be $\pm1$. $S_{33}\det(S)$ preserves or reverses $\moo$, respectively,  when $S=C_z(\phi),\Theta C_z(\phi)$ or $C_{2\perp}\Theta, C_{2\perp}$, respectively. Hence, bear in mind that the original spin space-operation $g_Q$ can be found by the following correspondence:
\begin{equation}
\begin{aligned}
&Q=\det(R)R: g_s=C_{z}(\phi), \Theta C_{z}(\phi)\\
&Q=-\det(R)R: g_s=C_{2\perp}\Theta, C_{2\perp}.
\end{aligned}\label{Qtog}
\end{equation}

For a given magnetic-order orientation, $\moo$, the operations preserving this direction form the stabilizer subgroup $\widetilde H_{\moo}$:
\begin{equation*}
    Q\moo=\moo,
    \qquad
    Q\in\widetilde H_{\moo}
    \subseteq\widetilde{\mathcal Q}.
\end{equation*}

The corresponding magnetic space-group $G_m^{\moo}$ is determined by these operations: $g_Q^{\moo}$ following Eq. \ref{Qtog}, with the $SO(2)$ rotation in the spin-space about the common magnetic axis $\moo$ chosen  for Eqs. \ref{W1} and \ref{W2} to be satisfied.

For $\widetilde{\beta}_j \notin \widetilde{H}_{\moo}$, an equivalent magnetic-order orientation can be found:
\begin{equation*}
	\moo'=\widetilde{\beta}_j\moo,
\end{equation*}
and the corresponding magnetic space-group can be found from $\widetilde{\beta}_j \widetilde{H}_{\moo} {\widetilde{\beta}_j}^{-1}$.

The orbit of a given orientation $\moo$ under $\widetilde{\mathcal Q}$ gives the symmetry-equivalent orientations of the corresponding Wyckoff MOO. Its multiplicity is therefore $|\widetilde{\mathcal Q}|/|\widetilde H_{\moo}|$. We apply this construction to all 1421 collinear SSGs and tabulate the Wyckoff MOOs for each SSG in S4.

\paragraph{Tensor transformations.}
A rank-$m$ tensor (spin-independent) $T_m(W)$ transforms under a spin space-group as follows. Consider $g=\{S\parallel R|\bm{t}\}$ in the spin space-group $G_s$. $g^W$  relates $W$ and $PW=\det(S)\det(R)RWS^{-1}=Q\circ W$ and relates the associated tenors by
\begin{equation}
    T_m(Q\circ W)=
    \eta_I^{\frac{\det(R)-1}{2}}
    \eta_\Theta^{\frac{\det(S)-1}{2}}
    [\det(R)R]^{\otimes m}
    T_m(W).\label{Tm}
\end{equation}
 Here, $\eta_I=\pm1$ and $\eta_\Theta=\pm1$ denote the inversion and time-reversal parities of the tensor, respectively.

We apply Eq.~\eqref{Tm} to four macroscopic quantities: the time-reversal-even and time-reversal-odd chiral pseudoscalars $X_+$ and $X_-$, electric polarization $\bm P$, and magnetization $\bm M$. Section~S2 examines in more detail how SSG symmetry constrains the orientation dependence of the two chiral pseudoscalars. For all four quantities, S4 tabulates the symmetry-adapted forms at the equivalent orientations of each Wyckoff MOO.

\subsection*{S1.3 Example: classification of MOOs for SSG 122.1.2.1.L}
\addcontentsline{toc}{subsection}{S1.3 Example: classification of MOOs for SSG 122.1.2.1.L}

\begin{table}[!htbp]
\centering
\renewcommand{\arraystretch}{1.8}
\setlength{\tabcolsep}{12pt}
\caption{Operations of SSG 122.1.2.1.L, where the magnetic axis is chosen to be $(0,0,1)$ and the translation parts in the real space operations have been omitted. The matrix form of each real space operation is: $E=\begin{pmatrix}1&0&0\\0&1&0\\0&0&1\end{pmatrix},C_{2z}=\begin{pmatrix}-1&0&0\\0&-1&0\\0&0&1\end{pmatrix},S_{4z}^{-}=\begin{pmatrix}0&1&0\\-1&0&0\\0&0&-1\end{pmatrix}, S_{4z}^{+}=\begin{pmatrix}0&-1&0\\1&0&0\\0&0&-1\end{pmatrix},C_{2y}=\begin{pmatrix}-1&0&0\\0&1&0\\0&0&-1\end{pmatrix},C_{2x}=\begin{pmatrix}1&0&0\\0&-1&0\\0&0&-1\end{pmatrix},\sigma_{da}=\begin{pmatrix}0&-1&0\\-1&0&0\\0&0&1\end{pmatrix},\sigma_{db}=\begin{pmatrix}0&1&0\\1&0&0\\0&0&1\end{pmatrix}$. For matrix forms of all real space point operations, refer to \ref{tab:point-group-operation-matrices}.}
\label{tab:moo122_spg_operations}
\begin{tabular}{cccc}
\toprule
$\{C_z(\phi)\parallel E\}$ & $\{C_z(\phi)\parallel C_{2z}\}$ &
$\{C_z(\phi)\parallel S_{4z}^{-}\}$ & $\{C_z(\phi)\parallel S_{4z}^{+}\}$\\
$\{\Theta C_z(\phi)\parallel C_{2y}\}$ & $\{\Theta C_z(\phi)\parallel C_{2x}\}$ &
$\{\Theta C_z(\phi)\parallel\sigma_{da}\}$ & $\{\Theta C_z(\phi)\parallel\sigma_{db}\}$\\
$\{C_{2x}\Theta C_z(\phi)\parallel E\}$ & $\{C_{2x}\Theta C_z(\phi)\parallel C_{2z}\}$ &
$\{C_{2x}\Theta C_z(\phi)\parallel S_{4z}^{-}\}$ & $\{C_{2x}\Theta C_z(\phi)\parallel S_{4z}^{+}\}$\\
$\{C_{2x} C_z(\phi)\parallel C_{2y}\}$ & $\{C_{2x}C_z(\phi)\parallel C_{2x}\}$ &
$\{C_{2x}C_z(\phi)\parallel\sigma_{da}\}$ & $\{C_{2x}C_z(\phi)\parallel\sigma_{db}\}$\\
\bottomrule
\end{tabular}
\end{table}

\begin{table}[!htbp]
\centering
\small
\setlength{\tabcolsep}{3pt}
\renewcommand{\arraystretch}{1.15}
\caption{The 16 matrices of $\widetilde{\mathcal Q}=\{Q=S_{33}\det(S)\det(R)R\}$ obtained from operations listed in Table \ref{tab:moo122_spg_operations}, respectively:
$R$ denotes the real space point operation, and $S_{33}=1 \text{ or } -1$ when $S=C_z(\phi), C_{2x}\Theta C_z(\phi) \text{ or } \Theta C_z(\phi), C_{2x}C_z(\phi))$, respectively while $\det(S)=1 \text{ or } -1$ when $S=C_z(\phi), C_{2x}C_z(\phi) \text{ or } \Theta C_z(\phi), C_{2x}\Theta C_z(\phi))$, respectively.}
\label{tab:moo122_operations}
\begin{tabular}{cccccccc}
\toprule
Element & Matrix & Element & Matrix & Element & Matrix & Element & Matrix\\
\midrule
$Q_1$ & $\begin{pmatrix}1&0&0\\0&1&0\\0&0&1\end{pmatrix}$ &
$Q_{2}$ & $\begin{pmatrix}-1&0&0\\0&-1&0\\0&0&1\end{pmatrix}$ &
$Q_{3}$ & $\begin{pmatrix}0&-1&0\\1&0&0\\0&0&1\end{pmatrix}$ &
$Q_{4}$ & $\begin{pmatrix}0&1&0\\-1&0&0\\0&0&1\end{pmatrix}$\\[4pt]
$Q_{5}$ & $\begin{pmatrix}-1&0&0\\0&1&0\\0&0&-1\end{pmatrix}$ &
$Q_{6}$ & $\begin{pmatrix}1&0&0\\0&-1&0\\0&0&-1\end{pmatrix}$ &
$Q_{7}$ & $\begin{pmatrix}0&1&0\\1&0&0\\0&0&-1\end{pmatrix}$ &
$Q_{8}$ & $\begin{pmatrix}0&-1&0\\-1&0&0\\0&0&-1\end{pmatrix}$\\[4pt]
$Q_9$ & $\begin{pmatrix}-1&0&0\\0&-1&0\\0&0&-1\end{pmatrix}$ &
$Q_{10}$ & $\begin{pmatrix}1&0&0\\0&1&0\\0&0&-1\end{pmatrix}$ &
$Q_{11}$ & $\begin{pmatrix}0&1&0\\-1&0&0\\0&0&-1\end{pmatrix}$ &
$Q_{12}$ & $\begin{pmatrix}0&-1&0\\1&0&0\\0&0&-1\end{pmatrix}$\\[4pt]
$Q_{13}$ & $\begin{pmatrix}1&0&0\\0&-1&0\\0&0&1\end{pmatrix}$ &
$Q_{14}$ & $\begin{pmatrix}-1&0&0\\0&1&0\\0&0&1\end{pmatrix}$ &
$Q_{15}$ & $\begin{pmatrix}0&-1&0\\-1&0&0\\0&0&1\end{pmatrix}$ &
$Q_{16}$ & $\begin{pmatrix}0&1&0\\1&0&0\\0&0&1\end{pmatrix}$\\[4pt]
\bottomrule
\end{tabular}
\end{table}

Next, we take collinear SSG 122.1.2.1.L as an example to demonstrate the complete
classification of MOOs from spin-group elements. As derived above, each
element determines a matrix $Q$ acting on $\moo$.  For this SSG, the SPG operations are listed in Table~\ref{tab:moo122_spg_operations}, and the corresponding $Q$ matrices  are listed in Table~\ref{tab:moo122_operations}, respectively. We first enumerate the subgroups $\widetilde H$ of $\widetilde{\mathcal Q}$. For each subgroup,
the vector $\moo=(n_x,n_y,n_z)^T$ left unchanged by all its operations  can be found by
\begin{equation}
V_{\widetilde H}=\bigcap_{\tilde g\in\widetilde H}\ker(\tilde g-I_0).
\label{eq:moo122_invariant_subspace}
\end{equation}
Every nonzero vector in $V_{\widetilde H}$
defines an orientation invariant under $\widetilde H$. Any linear combination
of vectors in this subspace is also a solution and forms a family of
allowed directions $\moo_{\widetilde{H}}$. Different subgroups $\widetilde H$ may give the same
solution space, in this case, we retain only the maximal subgroup among these subgroups,
which contains the complete set of operations fixing the direction unchanged and is therefore its stabilizer $\widetilde H=\widetilde{H}_{\moo_{\widetilde{H}}}$.

Applying this procedure to all subgroups, we merge those with the same
solution space, discard those with $V_{\widetilde H}=\{0\}$, and group
symmetry-equivalent solution spaces together, obtaining seven
symmetry-inequivalent Wyckoff MOOs their representative,
stabilizers, and their symmetry-adapted tensorial forms for chiral pseudoscalars \(X_\pm\), electric polarization and magnetization, listed in Tables~\ref{tab:q-1}, \ref{tab:q-2}, \ref{tab:q-3}, \ref{tab:q-4}, \ref{tab:q-5}, \ref{tab:q-6} and \ref{tab:q-7}.

\paragraph{A representative MOO: the $[010]$ direction.}
\begin{samepage}
As a concrete example, take the subgroup
\begin{equation*}
\widetilde H=\{Q_1,Q_{5},Q_{10},Q_{14}\}.
\end{equation*}
Solving Eq.~\eqref{eq:moo122_invariant_subspace} for this subgroup gives $n_x=n_z=0$, so
\begin{equation*}
V_{\widetilde H}=\operatorname{span}\{(0,1,0)^T\}.
\end{equation*}
Note that the smaller subgroup $\{Q_1,Q_{5}\}$ gives the same solution space.
The four-element subgroup $\widetilde H$ is therefore the complete stabilizer
of $\moo_{\widetilde{H}}=(0,1,0)^T$ along $y$ axis, with $\widetilde H_{\moo_{\widetilde{H}}}=\widetilde H$.
The associated magnetic point-group for this MOO can be found by the following steps:
firstly, obtain the spin space-group operations corresponding to $\widetilde{H}$:

\begin{equation*}
	\big\{\{C_{z}(\phi)\parallel E\},\{\Theta C_z(\phi)\parallel C_{2y}\},\{C_{2x}\Theta C_z(\phi)\parallel C_{2z}\},\{C_{2x}C_{z}(\phi)\parallel C_{2x}\}\big\},
\end{equation*}
and then obtain the re-oriented operations by $\moo_{\widetilde{H}}$:
\begin{equation*}
	\big\{\{C_{y}(\phi=0)\parallel E\},\{\Theta C_y(\phi=\pi)\parallel C_{2y}\},\{C_{2x}\Theta C_y(\phi=\pi)\parallel C_{2z}\},\{C_{2x}C_{y}(\phi=0)\parallel C_{2x}\}\big\}.
\end{equation*}
 All these spatial operations
are proper, so $X_+((0,1,0))$ is allowed to be nonvanishing. However, the antiunitary
operation $\Theta C_{2y}$  forces $X_-((0,1,0))=0$.

The coset decomposition can be written as
\begin{equation*}
\widetilde{\mathcal Q}=\widetilde H\cup Q_2\widetilde H\cup Q_3\widetilde H\cup Q_4\widetilde H.
\end{equation*}
Acting on $\moo_{\widetilde{H}}$ with the representatives
 gives the four symmetry-related orientations
\begin{equation*}
\left\{\begin{pmatrix}0\\1\\0\end{pmatrix},\begin{pmatrix}0\\-1\\0\end{pmatrix},\begin{pmatrix}-1\\0\\0\end{pmatrix},\begin{pmatrix}1\\0\\0\end{pmatrix}\right\}.
\end{equation*}
\end{samepage}
For $(1,0,0)$,  the subgroup $\widetilde{H}_{(1,0,0)}$ is
\begin{equation*}
\widetilde{H}_{(1,0,0)}=Q_4\widetilde{H} Q_4^{-1}
=\{Q_1,Q_6,Q_{10},Q_{13}\},
\end{equation*}
and the corresponding magnetic point-group is:

\begin{equation*}
	\big\{\{C_{x}(\phi=0)\parallel E\},\{\Theta C_x(\phi=\pi)\parallel C_{2x}\},\{C_{2y}\Theta C_x(\phi=\pi)\parallel C_{2z}\},\{C_{2y}C_{x}(\phi=0)\parallel C_{2y}\}\big\},
\end{equation*}

\clearpage
\begingroup
\makeatletter
\setlength{\@fptop}{0pt}
\setlength{\@fpsep}{12pt}
\setlength{\@fpbot}{0pt plus 1fil}
\makeatother

\begin{table}[p]
\centering
\fontsize{9}{10.5}\selectfont
\setlength{\tabcolsep}{2pt}
\renewcommand{\arraystretch}{1.0}
\captionsetup{font=footnotesize,skip=6pt}
\caption{ $\moo=(n_x,\,n_y,\,n_z)$ ($16g$ in Table~\ref{tab:MOO-table-ex}), $\widetilde{H}_{\moo}=\{Q_{1}\}$, $G_m^{\moo}=\big\{\{E\parallel E\}\big\}$, $X_+=A$, $X_-=B$, $\bm{P}=(P_3,P_2,P_1)$, $\bm{M}=(M_3,M_2,M_1)$.}\label{tab:q-1}
	\begin{tabular}{c|c|c|c|c|c|c|c}
	\hline\hline
	$\widetilde{\beta}_j$ & $g'$ & $\moo'$ & $\widetilde{H}_{\moo'}$ & $X_+$ & $X_-$ & $\bm P$& $\bm M$ \\ \hline
	$Q_{2}$ & $\{E\mathbin{\Vert}C_{2z}\}$ & $(-n_x,\,-n_y,\,n_z)$ &  $\{Q_{1}\}$ & $A$ & $B$ & $(-P_3,-P_2,P_1)$& $(-M_3,-M_2,M_1)$\\ \hline
	$Q_{3}$ & $\{E\mathbin{\Vert}S_{4z}^{-}\}$ & $(-n_y,\,n_x,\,n_z)$ & $\{Q_{1}\}$ & $-A$ & $-B$& $(P_2,-P_3,-P_1)$& $(-M_2,M_3,M_1)$ \\ \hline
	$Q_{4}$ & $\{E\mathbin{\Vert}S_{4z}^{+}\}$ & $(n_y,\,-n_x,\,n_z)$ & $\{Q_{1}\}$ & $-A$ & $-B$& $(-P_2,P_3,-P_1)$& $(M_2,-M_3,M_1)$ \\ \hline
	$Q_{5}$ & $\{\Theta\mathbin{\Vert}C_{2y}\}$ & $(-n_x,\,n_y,\,-n_z)$ & $\{Q_{1}\}$ & $A$ & $-B$& $(-P_3,P_2,-P_1)$& $(M_3,-M_2,M_1)$ \\ \hline
	$Q_{6}$ & $\{\Theta\mathbin{\Vert}C_{2x}\}$ & $(n_x,\,-n_y,\,-n_z)$ & $\{Q_{1}\}$ & $A$ & $-B$& $(P_3,-P_2,-P_1)$& $(-M_3,M_2,M_1)$ \\ \hline
	$Q_{7}$ & $\{\Theta\mathbin{\Vert}\sigma_{da}\}$ & $(n_y,\,n_x,\,-n_z)$ & $\{Q_{1}\}$ & $-A$ & $B$& $(-P_2,-P_3,P_1)$& $(-M_2,-M_3,M_1)$ \\ \hline
	$Q_{8}$ & $\{\Theta\mathbin{\Vert}\sigma_{db}\}$ & $(-n_y,\,-n_x,\,-n_z)$ & $\{Q_{1}\}$ & $-A$ & $B$& $(P_2,P_3,P_1)$& $(M_2,M_3,M_1)$ \\ \hline
	$Q_{9}$ & $\{C_{2\perp}\Theta\mathbin{\Vert}E\}$ & $(-n_x,\,-n_y,\,-n_z)$ & $\{Q_{1}\}$ & $A$ & $-B$& $(P_3,P_2,P_1)$& $(-M_3,-M_2,-M_1)$ \\ \hline
	$Q_{10}$ & $\{C_{2\perp}\Theta\mathbin{\Vert}C_{2z}\}$ & $(n_x,\,n_y,\,-n_z)$ & $\{Q_{1}\}$ & $A$ & $-B$& $(-P_3,-P_2,P_1)$& $(M_3,M_2,-M_1)$ \\ \hline
	$Q_{11}$ & $\{C_{2\perp}\Theta\mathbin{\Vert}S_{4z}^{-}\}$ & $(n_y,\,-n_x,\,-n_z)$ & $\{Q_{1}\}$ & $-A$ & $B$ & $(P_2,-P_3,-P_1)$& $(M_2,-M_3,-M_1)$\\ \hline
	$Q_{12}$ & $\{C_{2\perp}\Theta\mathbin{\Vert}S_{4z}^{+}\}$ & $(-n_y,\,n_x,\,-n_z)$ & $\{Q_{1}\}$ & $-A$ & $B$& $(-P_2,P_3,-P_1)$& $(-M_2,M_3,-M_1)$ \\ \hline
	$Q_{13}$ & $\{C_{2\perp}\mathbin{\Vert}C_{2y}\}$ & $(n_x,\,-n_y,\,n_z)$ & $\{Q_{1}\}$ & $A$ & $B$ & $(-P_3,P_2,-P_1)$& $(-M_3,M_2,-M_1)$\\ \hline
	$Q_{14}$ & $\{C_{2\perp}\mathbin{\Vert}C_{2x}\}$ & $(-n_x,\,n_y,\,n_z)$ & $\{Q_{1}\}$ & $A$ & $B$& $(P_3,-P_2,-P_1)$& $(M_3,-M_2,-M_1)$ \\ \hline
	$Q_{15}$ & $\{C_{2\perp}\mathbin{\Vert}\sigma_{da}\}$ & $(-n_y,\,-n_x,\,n_z)$ & $\{Q_{1}\}$ & $-A$ & $-B$& $(-P_2,-P_3,P_1)$& $(M_2,M_3,-M_1)$ \\ \hline
	$Q_{16}$ & $\{C_{2\perp}\mathbin{\Vert}\sigma_{db}\}$ & $(n_y,\,n_x,\,n_z)$ & $\{Q_{1}\}$ & $-A$ & $-B$& $(P_2,P_3,P_1)$& $(-M_2,-M_3,-M_1)$ \\ \hline\hline
	\end{tabular}
\end{table}

\begin{table}[p]
\centering
\fontsize{9}{10.5}\selectfont
\setlength{\tabcolsep}{2pt}
\renewcommand{\arraystretch}{1.0}
\captionsetup{font=footnotesize,skip=6pt}
\caption{ $\moo=(n_x,\,n_x,\,n_z)$ ($8f$ in Table~\ref{tab:MOO-table-ex}), $\widetilde{H}_{\moo}=\{Q_{1},Q_{16}\}$, $G_m^{\moo}=\big\{\{E\parallel E\},\{C_{2\perp}\mathbin{\Vert}\sigma_{db}\}\big\}$, $X_+=0$, $X_-=0$, $\bm P=(P_2,P_2,P_1)$, $\bm M=(-M_1,M_1,0)$.}\label{tab:q-2}
	\begin{tabular}{c|c|c|c|c|c|c|c}
		\hline\hline
		$\widetilde{\beta}_j$ & $g'$ & $\moo'$ & $\widetilde{H}_{\moo'}$ & $X_+$ & $X_-$& $\bm P$& $\bm M$ \\ \hline
		$Q_{2}$ & $\{E\mathbin{\Vert}C_{2z}\}$ & $(-n_x,\,-n_x,\,n_z)$ & $\{Q_{1},\,Q_{16}\}$ & $0$ & $0$ &$(-P_2,-P_2,P_1)$& $(M_1,-M_1,0)$ \\ \hline
		$Q_{3}$ & $\{E\mathbin{\Vert}S_{4z}^{-}\}$ & $(-n_x,\,n_x,\,n_z)$ & $\{Q_{1},\,Q_{15}\}$ & $0$ & $0$ &$(P_2,-P_2,-P_1)$& $(-M_1,-M_1,0)$ \\ \hline
		$Q_{4}$ & $\{E\mathbin{\Vert}S_{4z}^{+}\}$ & $(n_x,\,-n_x,\,n_z)$ & $\{Q_{1},\,Q_{15}\}$ & $0$ & $0$ &$(-P_2,P_2,-P_1)$& $(M_1,M_1,0)$ \\ \hline
		$Q_{5}$ & $\{\Theta\mathbin{\Vert}C_{2y}\}$ & $(-n_x,\,n_x,\,-n_z)$ & $\{Q_{1},\,Q_{15}\}$ & $0$ & $0$&$(-P_2,P_2,-P_1)$& $(-M_1,-M_1,0)$ \\ \hline
		$Q_{6}$ & $\{\Theta\mathbin{\Vert}C_{2x}\}$ & $(n_x,\,-n_x,\,-n_z)$ & $\{Q_{1},\,Q_{15}\}$ & $0$ & $0$&$(P_2,-P_2,-P_1)$& $(M_1,M_1,0)$ \\ \hline
		$Q_{7}$ & $\{\Theta\mathbin{\Vert}\sigma_{da}\}$ & $(n_x,\,n_x,\,-n_z)$ & $\{Q_{1},\,Q_{16}\}$ & $0$ & $0$&$(-P_2,-P_2,P_1)$& $(-M_1,M_1,0)$ \\ \hline
		$Q_{8}$ & $\{\Theta\mathbin{\Vert}\sigma_{db}\}$ & $(-n_x,\,-n_x,\,-n_z)$ & $\{Q_{1},\,Q_{16}\}$ & $0$ & $0$ &$(P_2,P_2,P_1)$& $(M_1,-M_1,0)$\\ \hline\hline
	\end{tabular}
\end{table}

\begin{table}[p]
\centering
\fontsize{9}{10.5}\selectfont
\setlength{\tabcolsep}{2pt}
\renewcommand{\arraystretch}{1.0}
\captionsetup{font=footnotesize,skip=6pt}
\caption{ $\moo=(n_x,\,0,\,n_z)$ ($8e$ in Table~\ref{tab:MOO-table-ex}), $\widetilde{H}_{\moo}=\{Q_{1},Q_{13}\}$, $G_m^{\moo}=\big\{\{E\parallel E\},\{C_{2\perp}\mathbin{\Vert}C_{2y}\}\big\}$, $X_+=A$, $X_-=B$, $\bm P=(0,P_1,0)$, $\bm M=(0,M_1,0)$.}\label{tab:q-3}
	\begin{tabular}{c|c|c|c|c|c|c|c}
		\hline\hline
		$\widetilde{\beta}_j$ & $g'$ & $\moo'$ & $\widetilde{H}_{\moo'}$ & $X_+$ & $X_-$& $\bm P$&$\bm M$ \\ \hline
		$Q_{2}$ & $\{E\mathbin{\Vert}C_{2z}\}$ & $(-n_x,\,0,\,n_z)$ & $\{Q_{1},\,Q_{13}\}$ & $A$ & $B$&$(0,-P_1,0)$& $(0,-M_1,0)$\\ \hline
		$Q_{3}$ & $\{E\mathbin{\Vert}S_{4z}^{-}\}$ & $(0,\,n_x,\,n_z)$ & $\{Q_{1},\,Q_{14}\}$ & $-A$ & $-B$&$(P_1,0,0)$& $(-M_1,0,0)$ \\ \hline
		$Q_{4}$ & $\{E\mathbin{\Vert}S_{4z}^{+}\}$ & $(0,\,-n_x,\,n_z)$ & $\{Q_{1},\,Q_{14}\}$ & $-A$ & $-B$&$(-P_1,0,0)$& $(M_1,0,0)$ \\ \hline
		$Q_{5}$ & $\{\Theta\mathbin{\Vert}C_{2y}\}$ & $(-n_x,\,0,\,-n_z)$ & $\{Q_{1},\,Q_{13}\}$ & $A$ & $-B$&$(0,P_1,0)$& $(0,-M_1,0)$ \\ \hline
		$Q_{6}$ & $\{\Theta\mathbin{\Vert}C_{2x}\}$ & $(n_x,\,0,\,-n_z)$ & $\{Q_{1},\,Q_{13}\}$ & $A$ & $-B$&$(0,-P_1,0)$& $(0,M_1,0)$ \\ \hline
		$Q_{7}$ & $\{\Theta\mathbin{\Vert}\sigma_{da}\}$ & $(0,\,n_x,\,-n_z)$ & $\{Q_{1},\,Q_{14}\}$ & $-A$ & $B$&$(-P_1,0,0)$& $(-M_1,0,0)$ \\ \hline
		$Q_{8}$ & $\{\Theta\mathbin{\Vert}\sigma_{db}\}$ & $(0,\,-n_x,\,-n_z)$ & $\{Q_{1},\,Q_{14}\}$ & $-A$ & $B$&$(P_1,0,0)$& $(M_1,0,0)$ \\\hline\hline
	\end{tabular}
\end{table}

\begin{table}[p]
\centering
\fontsize{9}{10.5}\selectfont
\setlength{\tabcolsep}{2pt}
\renewcommand{\arraystretch}{1.0}
\captionsetup{font=footnotesize,skip=6pt}
\caption{ $\moo=(n_x,\,n_y,\,0)$ ($8d$ in Table~\ref{tab:MOO-table-ex}), $\widetilde{H}_{\moo}=\{Q_{1},Q_{10}\}$, $G_m^{\moo}=\big\{\{E\parallel E\},\{C_{2\perp}\Theta\mathbin{\Vert}C_{2z}\}\big\}$, $X_+=A$, $X_-=0$, $\bm P=(0,0,P_1)$, $\bm M=(M_2,M_1,0)$.}\label{tab:q-4}
	\begin{tabular}{c|c|c|c|c|c|c|c}
		\hline\hline
		$\widetilde{\beta}_j$ & $g'$ & $\moo'$ & $\widetilde{H}_{\moo'}$ & $X_+$ & $X_-$&$\bm P$& $\bm M$ \\ \hline
		$Q_{2}$ & $\{E\mathbin{\Vert}C_{2z}\}$ & $(-n_x,\,-n_y,\,0)$ & $\{Q_{1},\,Q_{10}\}$ & $A$ & $0$&$(0,0,P_1)$& $(-M_2,-M_1,0)$ \\ \hline
		$Q_{3}$ & $\{E\mathbin{\Vert}S_{4z}^{-}\}$ & $(-n_y,\,n_x,\,0)$ & $\{Q_{1},\,Q_{10}\}$ & $-A$ & $0$&$(0,0,-P_1)$& $(-M_1,M_2,0)$ \\ \hline
		$Q_{4}$ & $\{E\mathbin{\Vert}S_{4z}^{+}\}$ & $(n_y,\,-n_x,\,0)$ & $\{Q_{1},\,Q_{10}\}$ & $-A$ & $0$&$(0,0,-P_1)$& $(M_1,-M_2,0)$ \\ \hline
		$Q_{5}$ & $\{\Theta\mathbin{\Vert}C_{2y}\}$ & $(-n_x,\,n_y,\,0)$ & $\{Q_{1},\,Q_{10}\}$ & $A$ & $0$&$(0,0,-P_1)$& $(M_2,-M_1,0)$ \\ \hline
		$Q_{6}$ & $\{\Theta\mathbin{\Vert}C_{2x}\}$ & $(n_x,\,-n_y,\,0)$ & $\{Q_{1},\,Q_{10}\}$ & $A$ & $0$&$(0,0,-P_1)$& $(-M_2,M_1,0)$ \\ \hline
		$Q_{7}$ & $\{\Theta\mathbin{\Vert}\sigma_{da}\}$ & $(n_y,\,n_x,\,0)$ & $\{Q_{1},\,Q_{10}\}$ & $-A$ & $0$&$(0,0,P_1)$& $(-M_1,-M_2,0)$ \\ \hline
		$Q_{8}$ & $\{\Theta\mathbin{\Vert}\sigma_{db}\}$ & $(-n_y,\,-n_x,\,0)$ & $\{Q_{1},\,Q_{10}\}$ & $-A$ & $0$&$(0,0,P_1)$& $(M_1,M_2,0)$ \\\hline\hline
	\end{tabular}
\end{table}

\begin{table}[p]
\centering
\fontsize{9}{10.5}\selectfont
\setlength{\tabcolsep}{2pt}
\renewcommand{\arraystretch}{1.0}
\captionsetup{font=footnotesize,skip=6pt}
\caption{ $\moo=(1,\,-1,\,0)$ ($4c$ in Table~\ref{tab:MOO-table-ex}), $\widetilde{H}_{\moo}=\{Q_{1},Q_{8}, Q_{10}, Q_{15}\}$, $G_m^{\moo}=\big\{\{E\parallel E\},\{\Theta\mathbin{\Vert}\sigma_{db}\},\{C_{2\perp}\Theta\mathbin{\Vert}C_{2z}\},\{C_{2\perp}\mathbin{\Vert}\sigma_{da}\}\big\}$, $X_+=0$, $X_-=0$, $\bm P=(0,0,P_1)$, $\bm M=(M_1,M_1,0)$.}\label{tab:q-5}
	\begin{tabular}{c|c|c|c|c|c|c|c}
		\hline\hline
		$\widetilde{\beta}_j$ & $g'$ & $\moo'$ & $\widetilde{H}_{\moo'}$ & $X_+$ & $X_-$&$\bm P$& $\bm M$ \\ \hline
	$Q_{2}$ & $\{E\mathbin{\Vert}C_{2z}\}$ & $(-1,\,1,\,0)$ & $\{Q_{1},\,Q_{8},\,Q_{10},\,Q_{15}\}$ & $0$ & $0$&$(0,0,P_1)$& $(-M_1,-M_1,0)$ \\ \hline
	$Q_{3}$ & $\{E\mathbin{\Vert}S_{4z}^{-}\}$ & $(1,\,1,\,0)$ & $\{Q_{1},\,Q_{7},\,Q_{10},\,Q_{16}\}$ & $0$ & $0$&$(0,0,-P_1)$& $(-M_1,M_1,0)$ \\ \hline
	$Q_{4}$ & $\{E\mathbin{\Vert}S_{4z}^{+}\}$ & $(-1,\,-1,\,0)$ & $\{Q_{1},\,Q_{7},\,Q_{10},\,Q_{16}\}$ & $0$ & $0$&$(0,0,-P_1)$& $(M_1,-M_1,0)$ \\ \hline\hline
	\end{tabular}
\end{table}

\begin{table}[p]
\centering
\fontsize{9}{10.5}\selectfont
\setlength{\tabcolsep}{2pt}
\renewcommand{\arraystretch}{1.0}
\captionsetup{font=footnotesize,skip=6pt}
\caption{ $\moo=(0,\,1,\,0)$ ($4b$ in Table~\ref{tab:MOO-table-ex}), $\widetilde{H}_{\moo}=\{Q_{1},Q_{5}, Q_{10}, Q_{14}\}$, $G_m^{\moo}=\big\{\{E\parallel E\},\{\Theta\mathbin{\Vert}C_{2y}\},\{C_{2\perp}\Theta\mathbin{\Vert}C_{2z}\},\{C_{2\perp}\mathbin{\Vert}C_{2x}\}\big\}$, $X_+=A$, $X_-=0$, $\bm P=(0,0,0)$, $\bm M=(M_1,0,0)$.}\label{tab:q-6}
	\begin{tabular}{c|c|c|c|c|c|c|c}
		\hline\hline
		$\widetilde{\beta}_j$ & $g'$ & $\moo'$ & $\widetilde{H}_{\moo'}$ & $X_+$ & $X_-$&$\bm P$& $\bm M$ \\ \hline
		$Q_{2}$ & $\{E\mathbin{\Vert}C_{2z}\}$ & $(0,\,-1,\,0)$ & $\{Q_{1},\,Q_{5},\,Q_{10},\,Q_{14}\}$ & $A$ & $0$&$(0,0,0)$& $(-M_1,0,0)$ \\ \hline
		$Q_{3}$ & $\{E\mathbin{\Vert}S_{4z}^{-}\}$ & $(-1,\,0,\,0)$ & $\{Q_{1},\,Q_{6},\,Q_{10},\,Q_{13}\}$ & $-A$ & $0$&$(0,0,0)$& $(0,M_1,0)$ \\ \hline
		$Q_{4}$ & $\{E\mathbin{\Vert}S_{4z}^{+}\}$ & $(1,\,0,\,0)$ & $\{Q_{1},\,Q_{6},\,Q_{10},\,Q_{13}\}$ & $-A$ & $0$&$(0,0,0)$& $(0,-M_1,0)$ \\ \hline\hline
	\end{tabular}
\end{table}

\begin{table}[p]
\centering
\fontsize{9}{10.5}\selectfont
\setlength{\tabcolsep}{2pt}
\renewcommand{\arraystretch}{1.0}
\captionsetup{font=footnotesize,skip=6pt}
\caption{ $\moo=(0,\,0,\,1)$ ($2a$ in Table~\ref{tab:MOO-table-ex}), $\widetilde{H}_{\moo}=\{Q_{1}, Q_{2}, Q_{3}, Q_{4}, Q_{13}, Q_{14}, Q_{15}, Q_{16}\}$, $G_m^{\moo}=\big\{\{E\parallel E\}, \{E\mathbin{\Vert}C_{2z}\}, \{E\mathbin{\Vert}S_{4z}^{-}\}, \{E\mathbin{\Vert}S_{4z}^{+}\}, \{C_{2\perp}\mathbin{\Vert}C_{2y}\}, \{C_{2\perp}\mathbin{\Vert}C_{2x}\},  \{C_{2\perp}\mathbin{\Vert}\sigma_{da}\}, \{C_{2\perp}\mathbin{\Vert}\sigma_{db}\}\big\}$, $X_+=0$, $X_-=0$,  $\bm P=(0,0,0)$, $\bm M=(0,0,0)$.}\label{tab:q-7}
	\begin{tabular}{c|c|c|c|c|c|c|c}
		\hline\hline
		$\widetilde{\beta}_j$ & $g'$ & $\moo'$ & $\widetilde{H}_{\moo'}$ & $X_+$ & $X_-$&$\bm P$& $\bm M$ \\ \hline
		$Q_{5}$ & $\{\Theta\mathbin{\Vert}C_{2y}\}$ & $(0,\,0,\,-1)$ & $\{Q_{1},\,Q_{2},\,Q_{3},\,Q_{4},\,Q_{13},\,Q_{14},\,Q_{15},\,Q_{16}\}$ & $0$ & $0$&$(0,0,0)$& $(0,0,0)$ \\ \hline\hline
	\end{tabular}
\end{table}

\begin{table}[p]
\centering
\fontsize{9}{10.5}\selectfont
\setlength{\tabcolsep}{2pt}
\renewcommand{\arraystretch}{1.0}
\captionsetup{font=footnotesize,skip=6pt}

	\caption{MOO Wyckoff table for collinear SSGs 111.1.2.1.L, 112.1.2.1.L, 113.1.2.1.L, 114.1.2.1.L, 121.1.2.1.L, 122.1.2.1.L}\label{tab:MOO-table-ex}
\begin{tabular}{c|c|c|c|c}
\hline\hline
	\textbf{Multiplicity} & \textbf{Letter} & \textbf{MPG} & \textbf{$\tilde{\beta}_j$} & \textbf{$\hat{n}$} \\ \hline
	\hline
	2 & $a$ & \begin{tabular}[c]{@{}c@{}}\(G_m^{a}=\bigl\{\)\(\{E\mathbin{\Vert} E\}\),\allowbreak{} \(\{E\mathbin{\Vert} C_{2z}\}\),\allowbreak{} \(\{E\mathbin{\Vert} S_{4z}^{-}\}\),\allowbreak{} \\\(\{E\mathbin{\Vert} S_{4z}^{+}\}\),\allowbreak{} \(\{C_{2\perp}\mathbin{\Vert} C_{2y}\}\),\allowbreak{} \(\{C_{2\perp}\mathbin{\Vert} C_{2x}\}\),\allowbreak{} \(\{C_{2\perp}\mathbin{\Vert} \sigma_{da}\}\),\allowbreak{} \(\{C_{2\perp}\mathbin{\Vert} \sigma_{db}\}\)\(\bigr\}\)\end{tabular} & \begin{tabular}[c]{@{}c@{}}
	  $\{E\mathbin{\Vert} E\}$ \\
	  $\{\Theta\mathbin{\Vert} C_{2y}\}$
	\end{tabular} & \begin{tabular}[c]{@{}c@{}}
	  $(0,\,0,\,1)$ \\
	  $(0,\,0,\,-1)$
	\end{tabular} \\
	\hline

	4 & $b$ & \(G_m^{b}=\bigl\{\)\(\{E\mathbin{\Vert} E\}\),\allowbreak{} \(\{\Theta\mathbin{\Vert} C_{2y}\}\),\allowbreak{} \(\{C_{2\perp}\Theta\mathbin{\Vert} C_{2z}\}\),\allowbreak{} \(\{C_{2\perp}\mathbin{\Vert} C_{2x}\}\)\(\bigr\}\) & \begin{tabular}[c]{@{}c@{}}
	  $\{E\mathbin{\Vert} E\}$ \\
	  $\{E\mathbin{\Vert} C_{2z}\}$ \\
	  $\{E\mathbin{\Vert} S_{4z}^{-}\}$ \\
	  $\{E\mathbin{\Vert} S_{4z}^{+}\}$
	\end{tabular} & \begin{tabular}[c]{@{}c@{}}
	  $(0,\,1,\,0)$ \\
	  $(0,\,-1,\,0)$ \\
	  $(-1,\,0,\,0)$ \\
	  $(1,\,0,\,0)$
	\end{tabular} \\
	\hline

	4 & $c$ & \(G_m^{c}=\bigl\{\)\(\{E\mathbin{\Vert} E\}\),\allowbreak{} \(\{\Theta\mathbin{\Vert} \sigma_{db}\}\),\allowbreak{} \(\{C_{2\perp}\Theta\mathbin{\Vert} C_{2z}\}\),\allowbreak{} \(\{C_{2\perp}\mathbin{\Vert} \sigma_{da}\}\)\(\bigr\}\) & \begin{tabular}[c]{@{}c@{}}
	  $\{E\mathbin{\Vert} E\}$ \\
	  $\{E\mathbin{\Vert} C_{2z}\}$ \\
	  $\{E\mathbin{\Vert} S_{4z}^{-}\}$ \\
	  $\{E\mathbin{\Vert} S_{4z}^{+}\}$
	\end{tabular} & \begin{tabular}[c]{@{}c@{}}
	  $(1,\,-1,\,0)$ \\
	  $(-1,\,1,\,0)$ \\
	  $(1,\,1,\,0)$ \\
	  $(-1,\,-1,\,0)$
	\end{tabular} \\
	\hline

	8 & $d$ & \(G_m^{d}=\bigl\{\)\(\{E\mathbin{\Vert} E\}\),\allowbreak{} \(\{C_{2\perp}\Theta\mathbin{\Vert} C_{2z}\}\)\(\bigr\}\) & \begin{tabular}[c]{@{}c@{}}
	  $\{E\mathbin{\Vert} E\}$ \\
	  $\{E\mathbin{\Vert} C_{2z}\}$ \\
	  $\{E\mathbin{\Vert} S_{4z}^{-}\}$ \\
	  $\{E\mathbin{\Vert} S_{4z}^{+}\}$ \\
	  $\{\Theta\mathbin{\Vert} C_{2y}\}$ \\
	  $\{\Theta\mathbin{\Vert} C_{2x}\}$ \\
	  $\{\Theta\mathbin{\Vert} \sigma_{da}\}$ \\
	  $\{\Theta\mathbin{\Vert} \sigma_{db}\}$
	\end{tabular} & \begin{tabular}[c]{@{}c@{}}
	  $(n_x,\,n_y,\,0)$ \\
	  $(-n_x,\,-n_y,\,0)$ \\
	  $(-n_y,\,n_x,\,0)$ \\
	  $(n_y,\,-n_x,\,0)$ \\
	  $(-n_x,\,n_y,\,0)$ \\
	  $(n_x,\,-n_y,\,0)$ \\
	  $(n_y,\,n_x,\,0)$ \\
	  $(-n_y,\,-n_x,\,0)$
	\end{tabular} \\
	\hline

	8 & $e$ & \(G_m^{e}=\bigl\{\)\(\{E\mathbin{\Vert} E\}\),\allowbreak{} \(\{C_{2\perp}\mathbin{\Vert} C_{2y}\}\)\(\bigr\}\) & \begin{tabular}[c]{@{}c@{}}
	  $\{E\mathbin{\Vert} E\}$ \\
	  $\{E\mathbin{\Vert} C_{2z}\}$ \\
	  $\{E\mathbin{\Vert} S_{4z}^{-}\}$ \\
	  $\{E\mathbin{\Vert} S_{4z}^{+}\}$ \\
	  $\{\Theta\mathbin{\Vert} C_{2y}\}$ \\
	  $\{\Theta\mathbin{\Vert} C_{2x}\}$ \\
	  $\{\Theta\mathbin{\Vert} \sigma_{da}\}$ \\
	  $\{\Theta\mathbin{\Vert} \sigma_{db}\}$
	\end{tabular} & \begin{tabular}[c]{@{}c@{}}
	  $(n_x,\,0,\,n_z)$ \\
	  $(-n_x,\,0,\,n_z)$ \\
	  $(0,\,n_x,\,n_z)$ \\
	  $(0,\,-n_x,\,n_z)$ \\
	  $(-n_x,\,0,\,-n_z)$ \\
	  $(n_x,\,0,\,-n_z)$ \\
	  $(0,\,n_x,\,-n_z)$ \\
	  $(0,\,-n_x,\,-n_z)$
	\end{tabular} \\
	\hline
	8 & $f$ & \(G_m^{f}=\bigl\{\)\(\{E\mathbin{\Vert} E\}\),\allowbreak{} \(\{C_{2\perp}\mathbin{\Vert} \sigma_{db}\}\)\(\bigr\}\) & \begin{tabular}[c]{@{}c@{}}
	  $\{E\mathbin{\Vert} E\}$ \\
	  $\{E\mathbin{\Vert} C_{2z}\}$ \\
	  $\{E\mathbin{\Vert} S_{4z}^{-}\}$ \\
	  $\{E\mathbin{\Vert} S_{4z}^{+}\}$ \\
	  $\{\Theta\mathbin{\Vert} C_{2y}\}$ \\
	  $\{\Theta\mathbin{\Vert} C_{2x}\}$ \\
	  $\{\Theta\mathbin{\Vert} \sigma_{da}\}$ \\
	  $\{\Theta\mathbin{\Vert} \sigma_{db}\}$
	\end{tabular} & \begin{tabular}[c]{@{}c@{}}
	  $(n_x,\,n_x,\,n_z)$ \\
	  $(-n_x,\,-n_x,\,n_z)$ \\
	  $(-n_x,\,n_x,\,n_z)$ \\
	  $(n_x,\,-n_x,\,n_z)$ \\
	  $(-n_x,\,n_x,\,-n_z)$ \\
	  $(n_x,\,-n_x,\,-n_z)$ \\
	  $(n_x,\,n_x,\,-n_z)$ \\
	  $(-n_x,\,-n_x,\,-n_z)$
	\end{tabular} \\
	\hline
	16 & $g$ & \(G_m^{g}=\bigl\{\)\(\{E\mathbin{\Vert} E\}\)\(\bigr\}\) & \begin{tabular}[c]{@{}c@{}}
	  $\{E\mathbin{\Vert} E\}$ \\
	  $\{E\mathbin{\Vert} C_{2z}\}$ \\
	  $\{E\mathbin{\Vert} S_{4z}^{-}\}$ \\
	  $\{E\mathbin{\Vert} S_{4z}^{+}\}$ \\
	  $\{\Theta\mathbin{\Vert} C_{2y}\}$ \\
	  $\{\Theta\mathbin{\Vert} C_{2x}\}$ \\
	  $\{\Theta\mathbin{\Vert} \sigma_{da}\}$ \\
	  $\{\Theta\mathbin{\Vert} \sigma_{db}\}$ \\
	  $\{C_{2\perp}\Theta\mathbin{\Vert} E\}$ \\
	  $\{C_{2\perp}\Theta\mathbin{\Vert} C_{2z}\}$ \\
	  $\{C_{2\perp}\Theta\mathbin{\Vert} S_{4z}^{-}\}$ \\
	  $\{C_{2\perp}\Theta\mathbin{\Vert} S_{4z}^{+}\}$ \\
	  $\{C_{2\perp}\mathbin{\Vert} C_{2y}\}$ \\
	  $\{C_{2\perp}\mathbin{\Vert} C_{2x}\}$ \\
	  $\{C_{2\perp}\mathbin{\Vert} \sigma_{da}\}$ \\
	  $\{C_{2\perp}\mathbin{\Vert} \sigma_{db}\}$
	\end{tabular} & \begin{tabular}[c]{@{}c@{}}
	  $(n_x,\,n_y,\,n_z)$ \\
	  $(-n_x,\,-n_y,\,n_z)$ \\
	  $(-n_y,\,n_x,\,n_z)$ \\
	  $(n_y,\,-n_x,\,n_z)$ \\
	  $(-n_x,\,n_y,\,-n_z)$ \\
	  $(n_x,\,-n_y,\,-n_z)$ \\
	  $(n_y,\,n_x,\,-n_z)$ \\
	  $(-n_y,\,-n_x,\,-n_z)$ \\
	  $(-n_x,\,-n_y,\,-n_z)$ \\
	  $(n_x,\,n_y,\,-n_z)$ \\
	  $(n_y,\,-n_x,\,-n_z)$ \\
	  $(-n_y,\,n_x,\,-n_z)$ \\
	  $(n_x,\,-n_y,\,n_z)$ \\
	  $(-n_x,\,n_y,\,n_z)$ \\
	  $(-n_y,\,-n_x,\,n_z)$ \\
	  $(n_y,\,n_x,\,n_z)$
	\end{tabular}\\\hline\hline
	\end{tabular}
\end{table}

\clearpage
\endgroup

\clearpage

\subsection*{S1.4 Catalog of Wyckoff MOOs for 962 collinear magnets at their experimental MOOs}
\addcontentsline{toc}{subsection}{S1.4 Catalog of Wyckoff MOOs for 962 collinear magnets at their experimental MOOs}

For each of the 962 collinear magnetic structures in MAGNDATA~\cite{mndata}, we assign the experimentally reported orientation to a Wyckoff MOO of its SSG. Tables~\ref{tab:material-nwyckoff-fm_fim}--\ref{tab:material-nwyckoff-pt_afm} list the assignments for 143 ferromagnets/ferrimagnets, 145 altermagnets, 472 \(\tau\varTheta\)-antiferromagnets and 202 \(I\varTheta\)-antiferromagnets, respectively. For each magnetic structure, the table provides its MAGNDATA identifier and chemical formula, SSG, and the corresponding Wyckoff MOO label.

Similar to the label of a crystallographic Wyckoff position, the Wyckoff MOO label consists of two parts: a multiplicity and a letter. The number preceding the Wyckoff letter gives the number of symmetry-equivalent orientations generated from the reported orientation, while the letter distinguishes different Wyckoff MOOs, ordered by increasing multiplicity in accordance with the convention for Wyckoff positions. Together, the multiplicity and the letter form the Wyckoff MOO label, distinguishing MOOs of different symmetry types within the same SSG. Different materials can belong to different Wyckoff MOOs of the same SSG. For example, the two BiCrO\(_3\) structures with MAGNDATA identifiers 0.138 and 0.139 share the same SSG, 15.1.1.1.L, but their reported orientations belong to \(2a\) and \(4c\), respectively.

Blue and magenta highlight the MAGNDATA identifiers and formulas of 2 and 75 structures, respectively. For these 77 structures, the magnet exhibits contrasting chiral responses between the experimental MOO and its SMEs (blue for \(X_+\) and magenta for \(X_-\), see S2.4).

\vspace{1cm}

\par\begingroup
\definecolor{SMContrastPlus}{HTML}{0052CC}
\definecolor{SMContrastMinus}{HTML}{B00060}
\fontsize{9}{11}\selectfont
\setlength{\parindent}{0pt}
\setlength{\parskip}{0pt}
\setlength{\tabcolsep}{3pt}
\renewcommand{\arraystretch}{1.0}
\setlength{\extrarowheight}{0pt}
\setlength{\LTleft}{\fill}
\setlength{\LTright}{\fill}
\setlength{\LTcapwidth}{\linewidth}
\setlength{\LTpre}{0pt}
\setlength{\LTpost}{0pt}
\captionsetup[longtable]{font=small,labelfont=bf,labelsep=period,justification=raggedright,singlelinecheck=false,skip=5pt}
\begin{longtable}{@{}>{\raggedright\arraybackslash}m{\dimexpr.27\linewidth-\tabcolsep\relax}>{\centering\advance\leftskip by -9pt\advance\rightskip by 9pt\arraybackslash}m{\dimexpr.134\linewidth-2\tabcolsep\relax}>{\centering\arraybackslash}m{\dimexpr.064\linewidth-\tabcolsep\relax}@{\hspace{\dimexpr.032\linewidth-.2pt\relax}\vrule width .4pt\hspace{\dimexpr.032\linewidth-.2pt\relax}}>{\raggedright\arraybackslash}m{\dimexpr.27\linewidth-\tabcolsep\relax}>{\centering\advance\leftskip by -9pt\advance\rightskip by 9pt\arraybackslash}m{\dimexpr.134\linewidth-2\tabcolsep\relax}>{\centering\arraybackslash}m{\dimexpr.064\linewidth-\tabcolsep\relax}@{}}
\caption{Classification of Wyckoff MOOs for 143 ferromagnets/ferrimagnets.}
\label{tab:material-nwyckoff-fm_fim}\\
\specialrule{\heavyrulewidth}{0pt}{0pt}
\rule[-4pt]{0pt}{24pt}\textbf{\shortstack{MAGNDATA ID\\and formula}} & \textbf{SSG} & \textbf{\shortstack{Mult.\\Letter}} & \rule[-4pt]{0pt}{24pt}\textbf{\shortstack{MAGNDATA ID\\and formula}} & \textbf{SSG} & \textbf{\shortstack{Mult.\\Letter}} \\
\specialrule{\lightrulewidth}{0pt}{0pt}
\endfirsthead
\multicolumn{6}{@{}l@{}}{\small\textbf{\tablename~\thetable.} Continued}\\[4pt]
\specialrule{\heavyrulewidth}{0pt}{0pt}
\rule[-4pt]{0pt}{24pt}\textbf{\shortstack{MAGNDATA ID\\and formula}} & \textbf{SSG} & \textbf{\shortstack{Mult.\\Letter}} & \rule[-4pt]{0pt}{24pt}\textbf{\shortstack{MAGNDATA ID\\and formula}} & \textbf{SSG} & \textbf{\shortstack{Mult.\\Letter}} \\
\specialrule{\lightrulewidth}{0pt}{0pt}
\endhead
\specialrule{\lightrulewidth}{0pt}{\belowrulesep}
\multicolumn{6}{r@{}}{\footnotesize Continued on next page}\\
\endfoot
\specialrule{\heavyrulewidth}{0pt}{\belowbottomsep}
\endlastfoot
0.138\_\(\mathrm{BiCrO_{3}}\) & 15.1.1.1.L & $2a$ & 0.139\_\(\mathrm{BiCrO_{3}}\) & 15.1.1.1.L & $4c$ \\
0.149\_\(\mathrm{Nd_{3}Ru_{4}Al_{12}}\) & 63.1.1.1.L & $2b$ & 0.173\_\(\mathrm{Pr_{3}Ru_{4}Al_{12}}\) & 63.1.1.1.L & $2b$ \\
0.176\_\(\mathrm{Mn_{3}Ti_{2}Te_{6}}\) & 163.1.1.1.L & $6c$ & 0.228\_\(\mathrm{TbCo_{2}}\) & 166.1.1.1.L & $2a$ \\
0.231\_\(\mathrm{TmMn_{3}O_{6}}\) & 59.1.1.1.L & $2a$ & 0.232\_\(\mathrm{TmMn_{3}O_{6}}\) & 59.1.1.1.L & $2b$ \\
0.234\_\(\mathrm{MnLaMnSbO_{6}}\) & 86.1.1.1.L & $4b$ & 0.235\_\(\mathrm{MnPrMnSbO_{6}}\) & 86.1.1.1.L & $2a$ \\
0.258\_\(\mathrm{Li_{3}Fe_{2}(PO_{4})_{3}}\) & 14.1.1.1.L & $2b$ & 0.259\_\(\mathrm{Li_{3}Fe_{2}(PO_{4})_{3}}\) & 148.1.1.1.L & $2a$ \\
0.266\_\(\mathrm{Na_{2}BaCo(VO_{4})_{2}}\) & 164.1.1.1.L & $2a$ & 0.274\_\(\mathrm{Mn_{4}N}\) & 221.1.1.1.L & $8b$ \\
0.275\_\(\mathrm{Mn_{3}AlN}\) & 221.1.1.1.L & $8b$ & 0.276\_\(\mathrm{Mn_{3}AlN}\) & 123.1.1.1.L & $4c$ \\
\end{longtable}
\vspace{2cm}

\begin{longtable}{@{}>{\raggedright\arraybackslash}m{\dimexpr.27\linewidth-\tabcolsep\relax}>{\centering\advance\leftskip by -9pt\advance\rightskip by 9pt\arraybackslash}m{\dimexpr.134\linewidth-2\tabcolsep\relax}>{\centering\arraybackslash}m{\dimexpr.064\linewidth-\tabcolsep\relax}@{\hspace{\dimexpr.032\linewidth-.2pt\relax}\vrule width .4pt\hspace{\dimexpr.032\linewidth-.2pt\relax}}>{\raggedright\arraybackslash}m{\dimexpr.27\linewidth-\tabcolsep\relax}>{\centering\advance\leftskip by -9pt\advance\rightskip by 9pt\arraybackslash}m{\dimexpr.134\linewidth-2\tabcolsep\relax}>{\centering\arraybackslash}m{\dimexpr.064\linewidth-\tabcolsep\relax}@{}}
\caption{Classification of Wyckoff MOOs for 145 altermagnets.}
\label{tab:material-nwyckoff-am}\\
\specialrule{\heavyrulewidth}{0pt}{0pt}
\rule[-4pt]{0pt}{24pt}\textbf{\shortstack{MAGNDATA ID\\and formula}} & \textbf{SSG} & \textbf{\shortstack{Mult.\\Letter}} & \rule[-4pt]{0pt}{24pt}\textbf{\shortstack{MAGNDATA ID\\and formula}} & \textbf{SSG} & \textbf{\shortstack{Mult.\\Letter}} \\
\specialrule{\lightrulewidth}{0pt}{0pt}
\endfirsthead
\multicolumn{6}{@{}l@{}}{\small\textbf{\tablename~\thetable.} Continued}\\[4pt]
\specialrule{\heavyrulewidth}{0pt}{0pt}
\rule[-4pt]{0pt}{24pt}\textbf{\shortstack{MAGNDATA ID\\and formula}} & \textbf{SSG} & \textbf{\shortstack{Mult.\\Letter}} & \rule[-4pt]{0pt}{24pt}\textbf{\shortstack{MAGNDATA ID\\and formula}} & \textbf{SSG} & \textbf{\shortstack{Mult.\\Letter}} \\
\specialrule{\lightrulewidth}{0pt}{0pt}
\endhead
\specialrule{\lightrulewidth}{0pt}{\belowrulesep}
\multicolumn{6}{r@{}}{\footnotesize Continued on next page}\\
\endfoot
\specialrule{\heavyrulewidth}{0pt}{\belowbottomsep}
\endlastfoot
0.1008\_\(\mathrm{Sr_{2}ErRuO_{6}}\) & 14.1.2.3.L & $2b$ & 0.1013\_\(\mathrm{Ba_{2}NdRuO_{6}}\) & 14.1.2.3.L & $4c$ \\
0.105\_\(\mathrm{ErVO_{3}}\) & 14.1.2.3.L & $2b$ & 0.112\_\(\mathrm{FeBO_{3}}\) & 167.1.2.3.L & $6b$ \\
0.113\_\(\mathrm{NiCO_{3}}\) & 167.1.2.3.L & $6c$ & 0.114\_\(\mathrm{CoCO_{3}}\) & 167.1.2.3.L & $6c$ \\
0.115\_\(\mathrm{MnCO_{3}}\) & 167.1.2.3.L & $6c$ & 0.116\_\(\mathrm{FeCO_{3}}\) & 167.1.2.3.L & $2a$ \\
0.118\_\(\mathrm{Ba_{5}Co_{5}ClO_{13}}\) & 194.1.2.6.L & $2a$ & 0.128\_\(\mathrm{FeSO_{4}F}\) & 15.1.2.3.L & $2a$ \\
0.131\_\(\mathrm{Mn(N(CN_{2}))_{2}}\) & 58.1.2.5.L & $2c$ & \textcolor{SMContrastMinus}{0.137\_\(\mathrm{Cu_{2}V_{2}O_{7}}\)} & 43.1.2.1.L & $2b$ \\
0.13\_\(\mathrm{Ca_{3}Co_{2-\mathit{x}}Mn_{\mathit{x}}O_{6}}\) & 161.1.2.1.L & $2a$ & 0.148\_\(\mathrm{La_{2}LiRuO_{6}}\) & 14.1.2.3.L & $2b$ \\
0.154\_\(\mathrm{Er_{2}Ru_{2}O_{7}}\) & 141.1.2.6.L & $2a$ & 0.15\_\(\mathrm{MnF_{2}}\) & 136.1.2.6.L & $2a$ \\
\end{longtable}
\vspace{1cm}

\begin{longtable}{@{}>{\raggedright\arraybackslash}m{\dimexpr.27\linewidth-\tabcolsep\relax}>{\centering\advance\leftskip by -9pt\advance\rightskip by 9pt\arraybackslash}m{\dimexpr.134\linewidth-2\tabcolsep\relax}>{\centering\arraybackslash}m{\dimexpr.064\linewidth-\tabcolsep\relax}@{\hspace{\dimexpr.032\linewidth-.2pt\relax}\vrule width .4pt\hspace{\dimexpr.032\linewidth-.2pt\relax}}>{\raggedright\arraybackslash}m{\dimexpr.27\linewidth-\tabcolsep\relax}>{\centering\advance\leftskip by -9pt\advance\rightskip by 9pt\arraybackslash}m{\dimexpr.134\linewidth-2\tabcolsep\relax}>{\centering\arraybackslash}m{\dimexpr.064\linewidth-\tabcolsep\relax}@{}}
\caption{Classification of Wyckoff MOOs for 472-$\tau\varTheta$ antiferromagnets.}
\label{tab:material-nwyckoff-taut_afm}\\
\specialrule{\heavyrulewidth}{0pt}{0pt}
\rule[-4pt]{0pt}{24pt}\textbf{\shortstack{MAGNDATA ID\\and formula}} & \textbf{SSG} & \textbf{\shortstack{Mult.\\Letter}} & \rule[-4pt]{0pt}{24pt}\textbf{\shortstack{MAGNDATA ID\\and formula}} & \textbf{SSG} & \textbf{\shortstack{Mult.\\Letter}} \\
\specialrule{\lightrulewidth}{0pt}{0pt}
\endfirsthead
\multicolumn{6}{@{}l@{}}{\small\textbf{\tablename~\thetable.} Continued}\\[4pt]
\specialrule{\heavyrulewidth}{0pt}{0pt}
\rule[-4pt]{0pt}{24pt}\textbf{\shortstack{MAGNDATA ID\\and formula}} & \textbf{SSG} & \textbf{\shortstack{Mult.\\Letter}} & \rule[-4pt]{0pt}{24pt}\textbf{\shortstack{MAGNDATA ID\\and formula}} & \textbf{SSG} & \textbf{\shortstack{Mult.\\Letter}} \\
\specialrule{\lightrulewidth}{0pt}{0pt}
\endhead
\specialrule{\lightrulewidth}{0pt}{\belowrulesep}
\multicolumn{6}{r@{}}{\footnotesize Continued on next page}\\
\endfoot
\specialrule{\heavyrulewidth}{0pt}{\belowbottomsep}
\endlastfoot
0.454\_\(\mathrm{PrScSb}\) & 139.2.1.1.L & $2a$ & 0.562\_\(\mathrm{Ce_{2}Ni_{3}Ge_{5}}\) & 72.2.1.1.L & $2c$ \\
0.563\_\(\mathrm{Ce_{2}Ni_{3}Ge_{5}}\) & 72.2.1.3.L & $2c$ & 0.598\_\(\mathrm{AlCr_{2}}\) & 139.2.1.1.L & $8e$ \\
0.651\_\(\mathrm{Er_{3}Cu_{4}Sn_{4}}\) & 12.2.1.1.L & $2a$ & 0.749\_\(\mathrm{Ba_{3}CoRu_{2}O_{9}}\) & 63.2.1.6.L & $2c$ \\
0.750\_\(\mathrm{Ba_{3}CoRu_{2}O_{9}}\) & 63.2.1.6.L & $2c$ & 0.799\_\(\mathrm{Sr_{2}Co_{2}O_{5}}\) & 46.2.1.3.L & $2a$ \\
0.965\_\(\mathrm{LuFe_{2}O_{4}}\) & 1.2.1.1.L & $2a$ & 1.100\_\(\mathrm{Cu_{2}MnSnS_{4}}\) & 5.2.1.1.L & $2b$ \\
1.101\_\(\mathrm{LuMnO_{3}}\) & 31.2.1.2.L & $2c$ & 1.103\_\(\mathrm{U_{2}Rh_{2}Sn}\) & 127.2.1.4.L & $2a$ \\
1.104\_\(\mathrm{Gd_{2}CuO_{4}}\) & 69.2.1.1.L & $2a$ & 1.106\_\(\mathrm{Pr_{2}CuO_{4}}\) & 69.2.1.1.L & $2a$ \\
1.107\_\(\mathrm{Sm_{2}CuO_{4}}\) & 69.2.1.1.L & $2b$ & 1.110\_\(\mathrm{ScMn_{6}Ge_{6}}\) & 191.2.1.1.L & $2a$ \\
\end{longtable}
\vspace{1cm}

\begin{longtable}{@{}>{\raggedright\arraybackslash}m{\dimexpr.27\linewidth-\tabcolsep\relax}>{\centering\advance\leftskip by -9pt\advance\rightskip by 9pt\arraybackslash}m{\dimexpr.134\linewidth-2\tabcolsep\relax}>{\centering\arraybackslash}m{\dimexpr.064\linewidth-\tabcolsep\relax}@{\hspace{\dimexpr.032\linewidth-.2pt\relax}\vrule width .4pt\hspace{\dimexpr.032\linewidth-.2pt\relax}}>{\raggedright\arraybackslash}m{\dimexpr.27\linewidth-\tabcolsep\relax}>{\centering\advance\leftskip by -9pt\advance\rightskip by 9pt\arraybackslash}m{\dimexpr.134\linewidth-2\tabcolsep\relax}>{\centering\arraybackslash}m{\dimexpr.064\linewidth-\tabcolsep\relax}@{}}
\caption{Classification of Wyckoff MOOs for 202 $I\varTheta$-antiferromagnets.}
\label{tab:material-nwyckoff-pt_afm}\\
\specialrule{\heavyrulewidth}{0pt}{0pt}
\rule[-4pt]{0pt}{24pt}\textbf{\shortstack{MAGNDATA ID\\and formula}} & \textbf{SSG} & \textbf{\shortstack{Mult.\\Letter}} & \rule[-4pt]{0pt}{24pt}\textbf{\shortstack{MAGNDATA ID\\and formula}} & \textbf{SSG} & \textbf{\shortstack{Mult.\\Letter}} \\
\specialrule{\lightrulewidth}{0pt}{0pt}
\endfirsthead
\multicolumn{6}{@{}l@{}}{\small\textbf{\tablename~\thetable.} Continued}\\[4pt]
\specialrule{\heavyrulewidth}{0pt}{0pt}
\rule[-4pt]{0pt}{24pt}\textbf{\shortstack{MAGNDATA ID\\and formula}} & \textbf{SSG} & \textbf{\shortstack{Mult.\\Letter}} & \rule[-4pt]{0pt}{24pt}\textbf{\shortstack{MAGNDATA ID\\and formula}} & \textbf{SSG} & \textbf{\shortstack{Mult.\\Letter}} \\
\specialrule{\lightrulewidth}{0pt}{0pt}
\endhead
\specialrule{\lightrulewidth}{0pt}{\belowrulesep}
\multicolumn{6}{r@{}}{\footnotesize Continued on next page}\\
\endfoot
\specialrule{\heavyrulewidth}{0pt}{\belowbottomsep}
\endlastfoot
\textcolor{SMContrastMinus}{0.1001\_\(\mathrm{PbMn_{2}Ni_{6}Te_{3}O_{18}}\)} & 176.1.2.2.L & $2a$ & 0.110\_\(\mathrm{Cr_{2}O_{3}}\) & 167.1.2.1.L & $6b$ \\
\textcolor{SMContrastMinus}{0.111\_\(\mathrm{Co_{4}Nb_{2}O_{9}}\)} & 165.1.2.1.L & $2a$ & \textcolor{SMContrastMinus}{0.125\_\(\mathrm{MnGeO_{3}}\)} & 148.1.2.1.L & $2a$ \\
0.126\_\(\mathrm{NpCo_{2}}\) & 227.1.2.1.L & $6a$ & \textcolor{SMContrastMinus}{0.142\_\(\mathrm{Fe_{2}TeO_{6}}\)} & 136.1.2.3.L & $2a$ \\
0.143\_\(\mathrm{Cr_{2}TeO_{6}}\) & 136.1.2.3.L & $4b$ & 0.144\_\(\mathrm{Cr_{2}WO_{6}}\) & 136.1.2.2.L & $4b$ \\
0.146\_\(\mathrm{EuZrO_{3}}\) & 62.1.2.2.L & $2a$ & \textcolor{SMContrastMinus}{0.147\_\(\mathrm{EuZrO_{3}}\)} & 62.1.2.2.L & $2b$ \\
0.14\_\(\mathrm{Gd_{5}Ge_{4}}\) & 62.1.2.3.L & $2a$ & \textcolor{SMContrastMinus}{0.155\_\(\mathrm{CaMnGe_{2}O_{6}}\)} & 15.1.2.2.L & $4c$ \\
0.156\_\(\mathrm{CaMnGe_{2}O_{6}}\) & 15.1.2.2.L & $2b$ & 0.161\_\(\mathrm{CoSe_{2}O_{5}}\) & 60.1.2.4.L & $2a$ \\
0.163\_\(\mathrm{MnPS_{3}}\) & 12.1.2.2.L & $2b$ & 0.16\_\(\mathrm{EuTiO_{3}}\) & 140.1.2.1.L & $4c$ \\
\end{longtable}

\endgroup

\clearpage

\subsection*{S1.5 Wyckoff MOOs from the symmetry of the paramagnetic Hamiltonian with SOC}
\addcontentsline{toc}{subsection}{S1.5 Wyckoff MOOs from the symmetry of the paramagnetic Hamiltonian with SOC}

An alternative derivation of the Wyckoff MOO classification starts
by adding SOC to the paramagnetic Hamiltonian before
introducing magnetic order. The symmetry group of the Hamiltonian
$\mathcal H_d=\mathcal H_{\rm lat}+\mathcal H_{\rm SOC}$ is the
type-II (grey) MSG $G_d$. Each spatial operation
$\{R|\bm t\}\in G_0$ (the space group of \(H_{lat}\)) now acts on the magnetic moments through the
axial-vector rotation $\det(R)R$. Since $\mathcal H_d$ also preserves
time reversal, $G_d$ contains both
\[
    \{\det(R)R\parallel R|\bm t\}
    \quad\text{and}\quad
    \varTheta\{\det(R)R\parallel R|\bm t\}.
\]
Writing $\eta=+1$ for the first operation and $\eta=-1$ for the
second, the exchange field transforms as
\[
    \bm M'(\bm r)
    =\eta\det(R)R\,\bm M\!\left(R^{-1}(\bm r-\bm t)\right).
\]

\begin{figure}[htbp]
  \centering
  \includegraphics[width=\linewidth]{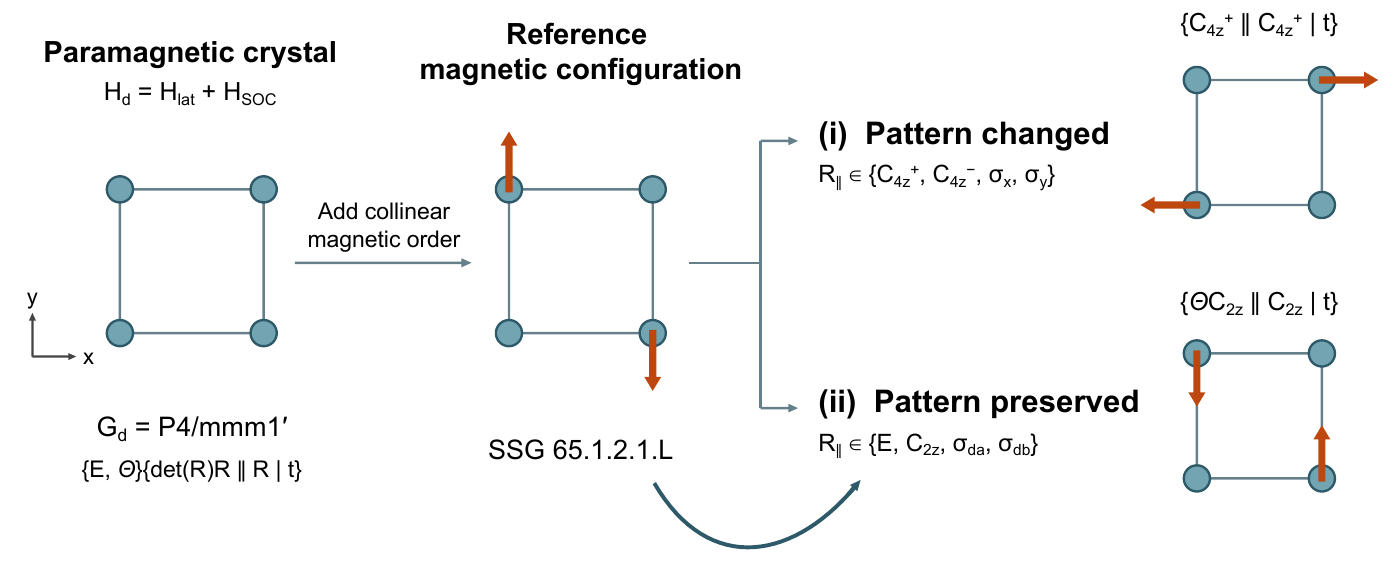}
  \caption{\textbf{Action of the symmetries of $H_d$ on a magnetic configuration.}
  Four magnetic atoms at $(\pm u,\pm u,0)$ in a tetragonal cell
  are viewed from $+z$. In $G_d=P4/mmm1'$, each spatial operation acts
  on magnetic moments through $\det(R)R$ and may be combined with time reversal $\varTheta$.
  In the reference magnetic configuration, only the upper-left and lower-right atoms carry magnetic
  moments, pointing along $+y$ and $-y$, respectively. The corresponding collinear SSG is
  \texttt{65.1.2.1.L}, whose real space operations form the space group $Cmmm$.
  In the upper-right panel, $C_{4z}^{+}$ moves the finite magnetic moments onto the other
  diagonal atoms, so it belongs to case~(i).
  In the lower-right panel, $\varTheta C_{2z}$ reverses both magnetic moments at their original
  atoms, giving $\boldsymbol M'(\boldsymbol r)=-\boldsymbol M(\boldsymbol r)$ at every magnetic
  atom, so it belongs to case~(ii).
  All operations \(R_{\parallel}\) in the $xy$ plane for each case are also listed:
  for case~(i), $C_{4z}^{+}$, $C_{4z}^{-}$, $\sigma_x$ and $\sigma_y$;
  for case~(ii), $E$, $C_{2z}$, $\sigma_{d_a}$ and $\sigma_{d_b}$.
  Multiplying an operation by $\sigma_z$ or by time reversal $\varTheta$
  generates the remaining operations belonging to each case.}
  \label{fig:magnetic-pattern}
\end{figure}

For collinear, coplanar and noncoplanar magnets alike, we distinguish two types of operations \(g_d \in G_d\) according to how they act on the magnetic moments field, i.e., whether the transformed field \(\bm M'\) differs from the original field \(\bm M\) by a single global rotation \(U\in O(3)\):
\[
\begin{aligned}
\text{(i) Pattern changed}\quad
  &\forall\,U,\ \exists\,\bm r
    \quad \bm M'(\bm r)\ne U\bm M(\bm r),\\
\text{(ii) Pattern preserved}\quad
  &\exists\,U,\ \forall\,\bm r
    \quad \bm M'(\bm r)=U\bm M(\bm r).
\end{aligned}
\]
Figure~\ref{fig:magnetic-pattern} illustrates the two cases on the same lattice. A \(g_d\) that changes the magnetic pattern belongs to case~(i); for example, an operation that maps a site carrying a finite magnetic moment
onto a site with zero magnetic moment.  And we retain the
operations in case~(ii) because the SMEs considered here share the
same lattice and magnetic pattern and differ only in their overall MOO.
\vspace{0.7cm}

\vspace{0.7cm}

We now demonstrate that the SSG of the reference magnetic
moment field identifies the spatial operations in
case~(ii) directly. A spatial operation $\{R|\bm t\}$ belongs to the
spatial part of the SSG operation if and only if there is a spin operation
$S$ such that $\{S\parallel R|\bm t\}$ leaves the reference magnetic
moment field invariant,
\[
    \bm M\!\left(R^{-1}(\bm r-\bm t)\right)
    = S^{-1}\bm M(\bm r)
    \qquad \text{for all }\bm r .
\]
For a magnetic structure with MOO $W$, the magnetic moment field is
$\bm M_W(\bm r)=W\bm M(\bm r)$, where $\bm M$ is the reference
field. Under $g_d$, this field transforms as
\[
\begin{aligned}
(g_d\bm M_W)(\bm r)
  &= \eta\det(R)R\,
     \bm M_W\!\left(R^{-1}(\bm r-\bm t)\right)\\
  &= \eta\det(R)R\,W
     \bm M\!\left(R^{-1}(\bm r-\bm t)\right)\\
  &= \eta\det(R)R\,W S^{-1}\bm M(\bm r).
\end{aligned}
\]
The transformed structure therefore has MOO
$W'=\eta\det(R)R\,W S^{-1}$.
Noting that $\eta=\det(S)$,
\(g_d\) belonging to case (ii) recovers the action $W'=Q\circ W$ of the auxiliary group
$\widetilde{\mathcal Q}$ derived above.

For collinear magnetic structure with the reference axis along $z$, we have
$\moo=W\hat{\bm z}$ and $S^{-1}\hat{\bm z}=S_{33}\hat{\bm z}$.
The action on the common magnetic axis therefore reduces to
\[
    \moo'=W'\hat{\bm z}
    =\underbrace{S_{33}\det(S)\det(R)R}_{Q_d}\,\moo ,
\]
which gives the same Wyckoff MOOs and associated SMEs as the
collinear construction above.

The paramagnetic space group thus provides the candidate spatial
operations. To classify the MOOs of a given material, one must still
determine which of these operations preserve its magnetic pattern
up to a global reorientation and identify their accompanying spin
operations. The SSG already contains this information, allowing us
to enumerate the Wyckoff MOOs and their associated SMEs directly
for all 1421 collinear SSGs.

\clearpage

\SMtables{2}
\section*{S2 Classification of spin-group indicated chirality in MOO space}
\addcontentsline{toc}{section}{S2 Classification of spin-group indicated chirality in MOO space}

\subsection*{S2.1 Transformation law for pseudoscalars $X(\nh)$ imposed by spin-group}
\addcontentsline{toc}{subsection}{S2.1 Transformation law for pseudoscalars \texorpdfstring{$X(\nh)$}{X(\^n)} imposed by spin-group}

Focus on pseudoscalar responses, namely, the inversion parity is $\eta_I=-1$. We further distinguish time-reversal even and odd ($\eta_{\Theta}=1$ and $-1$) responses, denoted as $X_+$ and $X_-$, respectively. Eq. \ref{Tm} then becomes
\begin{equation*}
    X_{+}(Q\circ W)
    =\det(R)X_{+}(W),
\end{equation*}

and

\begin{equation*}
    X_{-}(Q\circ W)
  =\det(S)\det(R)X_{-}(W).
\end{equation*}

We then consider collinear SSG.
Applying the operation $\{C_{2\perp}\Theta\parallel E\}$ ($S=\left(\begin{array}{ccc}-1&0&0\\0&1&0\\0&0&1\end{array}\right), R=I_0$),  $Q=S_{33}\det(S)\det(R)R$,  we have,

\begin{equation}
\begin{gathered}
    X_+(-\moo)=X_+(\moo),\\
    X_-(-\moo)=-X_-(\moo).
\end{gathered}
\end{equation}

For operations of the form

\begin{equation*}
    \{E\parallel R|\bm t\},
\end{equation*}

the transformation relations become

\begin{equation}\label{X+1}
    X_+\left(\det(R)R\moo\right)
    =
    \det(R)X_+(\moo),
\end{equation}

\begin{equation}\label{X-1}
    X_-\left(\det(R)R\moo\right)
    =
    \det(R)X_-(\moo).
\end{equation}

For operations containing time reversal operation $\Theta$,

\begin{equation*}
    \{\Theta\parallel R|\bm t\},
\end{equation*}

we obtain

\begin{equation}\label{X+2}
    X_+\left(\det(R)R\moo\right)
    =
    \det(R)X_+(\moo),
\end{equation}

\begin{equation}
    X_-\left(\det(R)R\moo\right)
    =
    -\det(R)X_-(\moo).\label{X-2}
\end{equation}

\subsection*{S2.2 21 classes of $X_{\pm}$}
\addcontentsline{toc}{subsection}{S2.2 21 classes of \texorpdfstring{$X_{\pm}$}{X\textpm}}

We then present a complete classification of  $X_{\pm}(\moo)$ responses by Eqs. \ref{X+1}, \ref{X-1}, \ref{X+2} and \ref{X-2}. By Eqs. \ref{X+1} and \ref{X+2}, we can construct point group $\mathcal{P}_{+}$ to constrain $X_{+}(\moo)$:
\begin{equation}
X_+(\det(\Tilde{R})\Tilde{R}\moo)=\det(\Tilde{R})X_+(\moo), \Tilde{R} \in \mathcal{P}_+,\label{P+}
\end{equation}
where $\mathcal{P}_{+}$ contains the point operations in the real-space: $\Tilde{R}\coloneqq R$ in both the nontrivial spin space-group operation $\{E\parallel R|\bm t\}$ and $\{\Theta\parallel R|\bm t\}$.

By Eqs. \ref{X-1} and \ref{X-2}, we can construct point group $\mathcal{P}_{-}$ to constrain $X_{-}(\moo)$:
\begin{equation}
	X_-(\det(\Tilde{R})\Tilde{R}\moo)=\det(\Tilde{R})X_-(\moo), \Tilde{R} \in \mathcal{P}_-,\label{P-}
    \end{equation}
where $\mathcal{P}_{-}$ contains the combined operations $\Tilde{R}$. Here $\Tilde{R}\coloneqq R$ for the nontrivial SSG operation $\{E\parallel R|\bm t\}$ and $\Tilde{R}\coloneqq IR$ for the nontrivial SSG operation $\{\Theta\parallel R|\bm t\}$.

Therefore, Eqs. \ref{P+} and \ref{P-} share the same form as
\begin{equation}
    X_\pm(\det(\Tilde{R})\Tilde{R}\moo)=\det(\Tilde{R})X_\pm(\moo), \Tilde{R} \in \mathcal{P}_\pm.\label{Ppm}
\end{equation}
For $X_{\pm}$ to be nonzero, $\mathcal{P}_{\pm}$ should not contain $I$. There are in total 21 point groups without  $I$: $C_n,n=1,2,3,4,6$, $D_n,n=2,3,4,6$, $C_s,C_{nv},n=2,3,4,6$, $C_{3h},D_{3h}$, $D_{2d},S_4$, $T, O, T_d$.
The allowed $X_+$ and $X_-$ textures are each classified by
these 21 noncentrosymmetric effective point-groups, respectively.
Their generators and symmetry-adapted lowest-order multipole
basis functions are listed in Table~\ref{tab:basis}.
Of the 1421 collinear SSGs, 941 contain no pure spatial inversion
$\op{E}{P}$ and permit a nonzero chirality texture, among which 289 allow only the time-reversal-even pseudoscalar \(X_+\), 252 allow only the time-reversal-odd pseudoscalar \(X_-\), and 400 allow both.
Table~\ref{tab:ssg-textures} lists these SSGs, their effective point groups and
lowest-order wave types for both responses, and the associated SPGs.

\subsection*{S2.3 Irreducible MOO domain and chirality texture}
\addcontentsline{toc}{subsection}{S2.3 Irreducible MOO domain and chirality texture}

Eq. \ref{Ppm} relate the chiral responses with symmetry equivalent MOOs.
For $X_\pm$, proper operation in $\mathcal{P_\pm}$ ($\det(\Tilde{R})=1$) gives the same response and improper operation in $\mathcal{P_\pm}$ ($\det(\Tilde{R})=-1$) gives the opposite response, respectively.
These symmetry relations divide the MOO sphere into regions
whose responses are related.
A minimal region from which the response over the full sphere
can be reconstructed is called an irreducible MOO domain.
Applying the $|\mathcal P_\pm|$ operations of the effective
point group to one irreducible domain produces
$|\mathcal P_\pm|$ symmetry-related domains.
The MOO-reversal relation further connects each domain to
its antipodal counterpart.
Since $\mathcal P_\pm$ is noncentrosymmetric for an allowed
response, this gives a total of $2|\mathcal P_\pm|$
symmetry-related domains covering the sphere.
Each irreducible domain therefore occupies a fraction
\begin{equation*}
\frac{\Omega_{\rm irr}}{4\pi}
=\frac{1}{2|\mathcal P_\pm|}
\end{equation*}
of the full sphere, where $\Omega_{\rm irr}$ is the solid
angle occupied by the domain and $4\pi$ is the solid angle
of the full sphere.
For effective groups containing improper operations,
the fractions are $1/4$, $1/8$, $1/8$ and $1/16$ for
$C_s$, $C_{2v}$, $S_4$ and $D_{2d}$;
$1/12$, $1/16$, $1/12$ and $1/24$ for
$C_{3v}$, $C_{4v}$, $C_{3h}$ and $D_{3h}$;
and $1/24$ and $1/48$ for $C_{6v}$ and $T_d$, respectively.

Distinct directions in the interior of an irreducible domain
are not related by symmetry, so their relative responses
are not fixed by these symmetry relations.
Once the response is known throughout this domain, its values
in all other domains can be reconstructed using the relations in \ref{Ppm}.
Experimentally, measurements therefore need to cover only
one irreducible domain, reducing the number of MOO directions
at which the response must be measured.
The chosen irreducible domains for all 21 symmetry classes
of each response are marked by cyan dashed boundaries in
Figs.~\ref{fig:chirality texture +} and \ref{fig:chirality texture -}.
The labelled fractions give their solid-angle areas relative
to the full sphere, namely $\Omega_{\rm irr}/4\pi$.

Therefore, these sign relations between distinct irreducible MOO domains naturally determine the alternating chiral response in spherical
symmetry maps shown in Figs.~\ref{fig:chirality texture +} and \ref{fig:chirality texture -} for the 21 effective
point-group types of $X_+$ and $X_-$, respectively. We termed the alternating pattern for chiral pseudoscalar as chirality texture

\clearpage

\begin{landscape}
\begin{table}[p]\centering
\caption{Effective point groups and lowest-order basis functions for pseudoscalars \(X_+\) and \(X_-\).}
\label{tab:basis}
\begin{minipage}[t]{0.49\linewidth}\centering\small
\textbf{a\quad $X_+$}\par\vspace{5pt}
\begin{tabular}{@{}p{12mm}p{34mm}p{76mm}@{}}\toprule
$\Pp$ & Generators & Lowest-order term\\\midrule
\multicolumn{3}{c}{$s$ wave ($\ell=0$)}\\
$C_1$ &$E$ &$1$\\
$C_2$ &$C_{2z}$ &$1$\\
$D_2$ &$\{C_{2z},C_{2x}\}$ &$1$\\
$C_3$ &$C_3^{+}$ &$1$\\
$D_3$ &$\{C_3^{+},C_{2x}\}$ &$1$\\
$C_4$ &$C_{4z}^{+}$ &$1$\\
$D_4$ &$\{C_{4z}^{+},C_{2x}\}$ &$1$\\
$C_6$ &$C_6^{+}$ &$1$\\
$D_6$ &$\{C_6^{+},C_{2x}\}$ &$1$\\
$T$ &$\{C_{2x},C_{31}^{+}\}$ &$1$\\
$O$ &$\{C_{4z}^{+},C_{31}^{+}\}$ &$1$\\
\multicolumn{3}{c}{$d$ wave ($\ell=2$)}\\
$C_s$ &$\sigma_y$ &$\{n_xn_y,n_yn_z\}$\\
$C_{2v}$ &$\{C_{2z},\sigma_y\}$ &$n_xn_y$\\
$S_4$ &$S_{4z}^{-}$ &$\{n_x^2-n_y^2,n_xn_y\}$\\
$D_{2d}$ &$\{S_{4z}^{-},\sigma_y\}$ &$n_xn_y$\\
\multicolumn{3}{c}{$g$ wave ($\ell=4$)}\\
$C_{3v}$ &$\{C_3^{+},\sigma_y\}$ &$n_yn_z(3n_x^2-n_y^2)$\\
$C_{4v}$ &$\{C_{4z}^{+},\sigma_y\}$ &$n_xn_y(n_x^2-n_y^2)$\\
$C_{3h}$ &$\{C_3^{+},\sigma_z\}$ &$\{n_xn_z(n_x^2-3n_y^2),n_yn_z(3n_x^2-n_y^2)\}$\\
$D_{3h}$ &$\{C_3^{+},C_{2x},\sigma_z\}$ &$n_yn_z(3n_x^2-n_y^2)$\\
\multicolumn{3}{c}{$i$ wave ($\ell=6$)}\\
$C_{6v}$ &$\{C_6^{+},\sigma_y\}$ &$n_xn_y(3n_x^4-10n_x^2n_y^2+3n_y^4)$\\
$T_d$ &$\{S_{4z}^{-},C_{31}^{+}\}$ &$(n_x^2-n_y^2)(n_y^2-n_z^2)(n_z^2-n_x^2)$\\\bottomrule
\end{tabular}
\end{minipage}\hfill
\begin{minipage}[t]{0.49\linewidth}\centering\small
\textbf{b\quad $X_-$}\par\vspace{5pt}
\begin{tabular}{@{}p{12mm}p{34mm}p{76mm}@{}}\toprule
$\Pm$ & Generators & Lowest-order term\\\midrule
\multicolumn{3}{c}{$p$ wave ($\ell=1$)}\\
$C_1$ &$E$ &$\{n_x,n_y,n_z\}$\\
$C_2$ &$C_{2z}$ &$n_z$\\
$C_s$ &$\sigma_y$ &$\{n_x,n_z\}$\\
$C_{2v}$ &$\{C_{2z},\sigma_y\}$ &$n_z$\\
$C_3$ &$C_3^{+}$ &$n_z$\\
$C_{3v}$ &$\{C_3^{+},\sigma_y\}$ &$n_z$\\
$C_4$ &$C_{4z}^{+}$ &$n_z$\\
$C_{4v}$ &$\{C_{4z}^{+},\sigma_y\}$ &$n_z$\\
$C_6$ &$C_6^{+}$ &$n_z$\\
$C_{6v}$ &$\{C_6^{+},\sigma_y\}$ &$n_z$\\
\multicolumn{3}{c}{$f$ wave ($\ell=3$)}\\
$D_2$ &$\{C_{2z},C_{2x}\}$ &$n_xn_yn_z$\\
$D_3$ &$\{C_3^{+},C_{2x}\}$ &$n_x(n_x^2-3n_y^2)$\\
$S_4$ &$S_{4z}^{-}$ &$\{n_xn_yn_z,n_z(n_x^2-n_y^2)\}$\\
$D_{2d}$ &$\{S_{4z}^{-},\sigma_y\}$ &$n_z(n_x^2-n_y^2)$\\
$C_{3h}$ &$\{C_3^{+},\sigma_z\}$ &$\{n_x(n_x^2-3n_y^2),n_y(3n_x^2-n_y^2)\}$\\
$D_{3h}$ &$\{C_3^{+},C_{2x},\sigma_z\}$ &$n_x(n_x^2-3n_y^2)$\\
$T$ &$\{C_{2x},C_{31}^{+}\}$ &$n_xn_yn_z$\\
$T_d$ &$\{S_{4z}^{-},C_{31}^{+}\}$ &$n_xn_yn_z$\\
\multicolumn{3}{c}{$h$ wave ($\ell=5$)}\\
$D_4$ &$\{C_{4z}^{+},C_{2x}\}$ &$n_xn_yn_z(n_x^2-n_y^2)$\\
\multicolumn{3}{c}{$k$ wave ($\ell=7$)}\\
$D_6$ &$\{C_6^{+},C_{2x}\}$ &$n_xn_yn_z(3n_x^4-10n_x^2n_y^2+3n_y^4)$\\
\multicolumn{3}{c}{$m$ wave ($\ell=9$)}\\
$O$ &$\{C_{4z}^{+},C_{31}^{+}\}$ &$n_xn_yn_z(n_x^2-n_y^2)(n_y^2-n_z^2)(n_x^2-n_z^2)$\\\bottomrule
\end{tabular}
\end{minipage}
\par\vspace{6pt}\footnotesize\textit{Coordinate convention.} The principal rotation or rotoinversion axis is chosen as \(z\). When vertical mirror planes containing the \(z\)-axis are present, one of them is chosen as the \(xz\) plane (denoted as \(\sigma_y\)). If such vertical mirrors are absent but twofold axes lie in the \(xy\) plane, one of these axes is chosen as \(x\). For groups containing a mirror plane perpendicular to the \(z\)-axis, \(\sigma_z\) denotes the reflection in the \(xy\) plane. For the cubic groups, \(x\), \(y\), and \(z\) are the conventional cubic axes, and \(C_{31}^{+}\) is the threefold rotation about the \([111]\) direction (i.e., the body diagonal of the conventional cubic cell). All symmetry operations and the lowest-order basis functions of the point group are written in this convention.
\end{table}

\end{landscape}
\clearpage

\begin{landscape}
\begin{figure}[p]
    \centering
    \includegraphics[height=157mm]{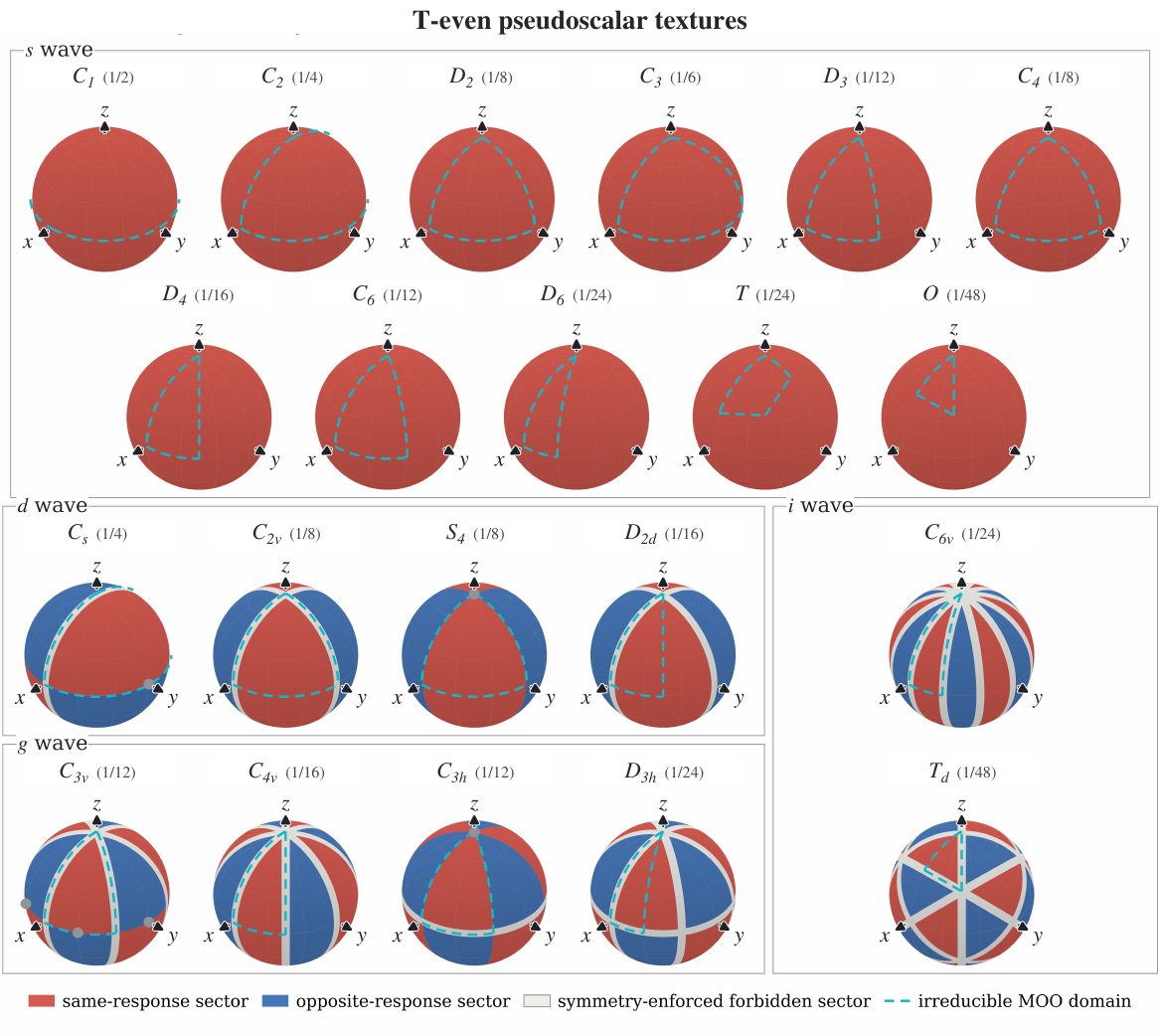}
    \caption{Symmetry maps of the 21 noncentrosymmetric effective point groups $\Pp$ for the even branch. Red and blue indicate the same-response and opposite-response sectors; grey regions mark symmetry-enforced forbidden orientations. Cyan dashed boundaries delimit an irreducible MOO domain; the fraction in parentheses gives its solid angle relative to the full sphere.}
    \label{fig:chirality texture +}
\end{figure}
\clearpage

\begin{figure}[p]
    \centering
    \includegraphics[height=157mm]{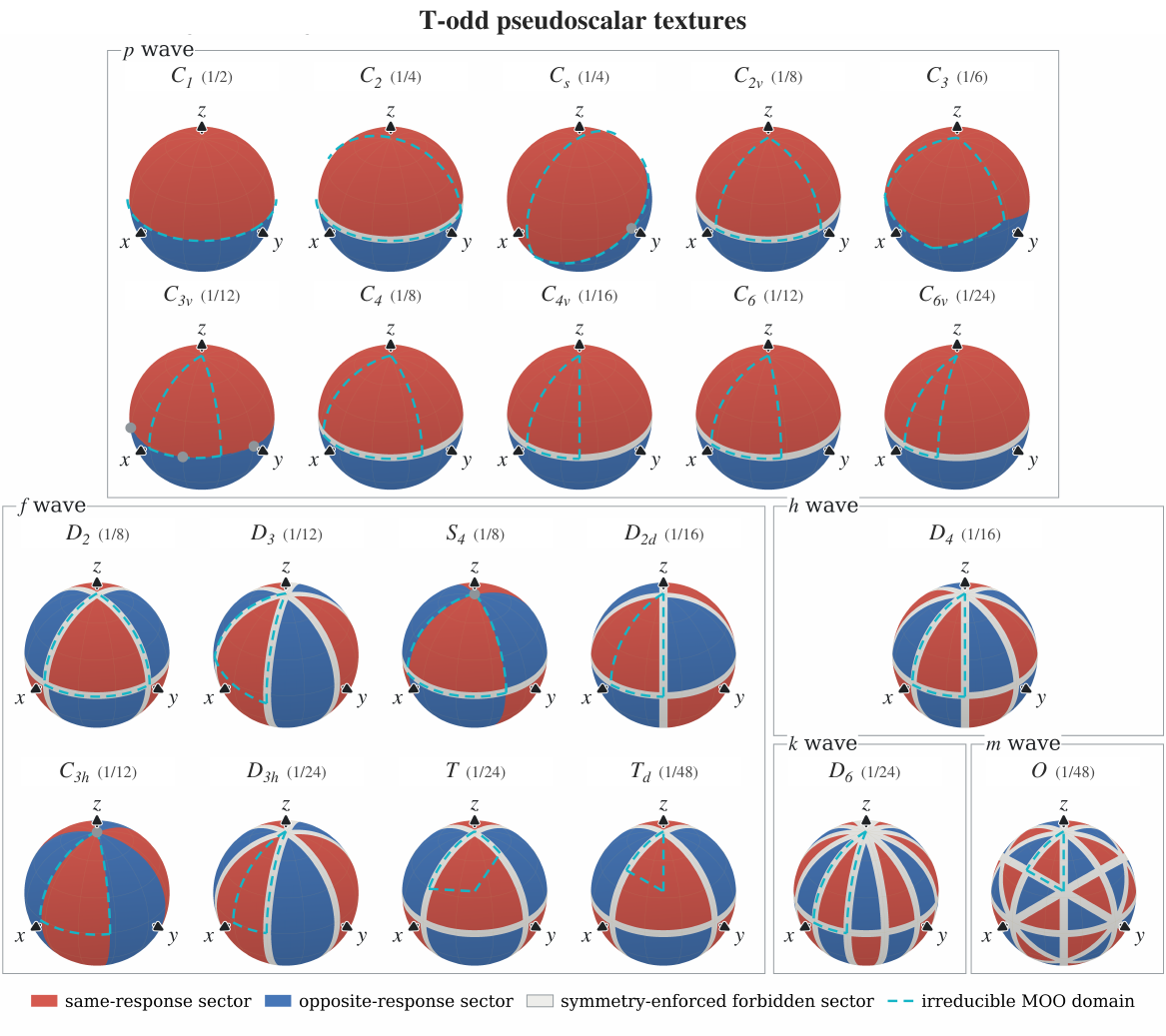}
    \caption{Symmetry maps of the 21 noncentrosymmetric effective point groups $\Pm$ for the odd branch. The colors and the fractions in parentheses are the same as in Fig.~\ref{fig:chirality texture +}.}
    \label{fig:chirality texture -}
\end{figure}
\end{landscape}

\begin{landscape}
\footnotesize
\begin{longtable}{@{}p{36mm}p{15mm}p{16mm}p{15mm}p{16mm}p{157mm}@{}}
\caption{The tabulation of 941 collinear SSGs hosting nonzero chirality texture. A dash denotes that the response is forbidden.}\label{tab:ssg-textures}\\
\toprule SPG & $\mathcal P_+$ & $X_+$ wave & $\mathcal P_-$ & $X_-$ wave & SSGs\\\midrule\endfirsthead
\multicolumn{6}{l}{\small\itshape The tabulation of 941 collinear SSGs hosting nonzero chirality texture continued}\\\toprule SPG & $\mathcal P_+$ & $X_+$ wave & $\mathcal P_-$ & $X_-$ wave & SSGs\\\midrule\endhead
\midrule\multicolumn{6}{r}{\footnotesize Continued on next page}\\\endfoot\bottomrule\endlastfoot
$^{1}1^{\infty m}1$ & $C_{1}$ & $s$ & $C_{1}$ & $p$ & \mbox{1.1.1.1.L} \\
$^{1}1^{\infty/mm}1$ & $C_{1}$ & $s$ & $C_{i}$ & \textemdash & \mbox{1.2.1.1.L} \\
$^{\overline{1}}\overline{1}^{\infty m}1$ & $C_{i}$ & \textemdash & $C_{1}$ & $p$ & \mbox{2.1.2.1.L} \\
$^{1}2^{\infty m}1$ & $C_{2}$ & $s$ & $C_{2}$ & $p$ & \mbox{3.1.1.1.L}, \mbox{4.1.1.1.L}, \mbox{5.1.1.1.L} \\
$^{\overline{1}}2^{\infty m}1$ & $C_{2}$ & $s$ & $C_{s}$ & $p$ & \mbox{3.1.2.1.L}, \mbox{4.1.2.1.L}, \mbox{5.1.2.1.L} \\
$^{1}2^{\infty/mm}1$ & $C_{2}$ & $s$ & $C_{2h}$ & \textemdash & \mbox{3.2.1.1.L}, \mbox{3.2.1.2.L}, \mbox{3.2.1.3.L}, \mbox{3.2.1.4.L}, \mbox{4.2.1.1.L}, \mbox{5.2.1.1.L}, \mbox{5.2.1.2.L}, \mbox{5.2.1.3.L} \\
$^{1}m^{\infty m}1$ & $C_{s}$ & $d$ & $C_{s}$ & $p$ & \mbox{6.1.1.1.L}, \mbox{7.1.1.1.L}, \mbox{8.1.1.1.L}, \mbox{9.1.1.1.L} \\
$^{\overline{1}}m^{\infty m}1$ & $C_{s}$ & $d$ & $C_{2}$ & $p$ & \mbox{6.1.2.1.L}, \mbox{7.1.2.1.L}, \mbox{8.1.2.1.L}, \mbox{9.1.2.1.L} \\
\end{longtable}

\end{landscape}
\clearpage

\normalsize
\section*{S2.4 Material catalogue for spin-group indicated chirality}
\addcontentsline{toc}{subsection}{S2.4 Material catalogue for spin-group indicated chirality}

The 941 collinear SSGs in Table~\ref{tab:ssg-textures} allow at least one
nonzero pseudoscalar response.
Matching these SSGs to the 962 collinear magnetic structures reported in MAGNDATA~\cite{mndata}
identifies 332 magnetic
structures with 256 distinct chemical formulas.
These magnetic structures cover
111 SSGs.

The complete list of magnetic structures is given in
Tables~\ref{tab:chirality-fm-fim}--\ref{tab:chirality-202} for 21 FMs/FiMs, 29 AMs, 80 $\tau \varTheta$-AFMs and 202 $I\varTheta$-AFMs, respectively.
For each magnetic structure, Tables~\ref{tab:chirality-fm-fim}--\ref{tab:chirality-202} give its MAGNDATA
identifier and chemical formula, its SSG and corresponding SPG,
and the effective point group ($\Pp$ and $\Pm$) and wave character (chirality texture) for each of the
two chiral responses. Of the 332 magnetic structures, 77 exhibit
contrasting chiral responses for the magnet at the experimental
MOO versus its SMEs. A dash in a wave column denotes a response forbidden at every Wyckoff MOO. The MAGNDATA identifiers and chemical formulas
are shown in blue for the 2 structures with contrasting $X_+$
responses and in magenta for the 75 structures with contrasting
$X_-$ responses.

\normalsize
\begingroup
\definecolor{SMContrastPlus}{HTML}{0052CC}
\definecolor{SMContrastMinus}{HTML}{B00060}
\footnotesize\rmfamily\upshape
\setlength{\tabcolsep}{2pt}
\renewcommand{\arraystretch}{1.15}

\begin{longtable}{@{}>{\raggedright\arraybackslash}p{63mm}>{\raggedright\arraybackslash}p{\dimexpr\linewidth-119mm-10\tabcolsep\relax}>{\centering\arraybackslash}p{12mm}>{\centering\arraybackslash}p{16mm}>{\centering\arraybackslash}p{12mm}>{\centering\arraybackslash}p{16mm}@{}}
\caption{Catalogue of FM, FiM and compensated FiM  --- 21 structures.}\label{tab:chirality-fm-fim}\\
\toprule \textbf{Magnetic structure} & \textbf{SSG (SPG)} & \textbf{\boldmath$\mathcal P_+$} & \textbf{\boldmath$X_+$ wave} & \textbf{\boldmath$\mathcal P_-$} & \textbf{\boldmath$X_-$ wave}\\\midrule\endfirsthead
\multicolumn{6}{l}{\small\itshape Catalogue of FM, FiM and compensated FiM continued}\\\toprule \textbf{Magnetic structure} & \textbf{SSG (SPG)} & \textbf{\boldmath$\mathcal P_+$} & \textbf{\boldmath$X_+$ wave} & \textbf{\boldmath$\mathcal P_-$} & \textbf{\boldmath$X_-$ wave}\\\midrule\endhead
\midrule\multicolumn{6}{r}{\footnotesize Continued on next page}\\\endfoot\bottomrule\endlastfoot
\texttt{2.74}\_$\mathrm{BaDy}_{2}\mathrm{O}_{4}$ (FiM) & \texttt{4.1.1.1.L} ($^{1}2^{\infty m}1$) & $C_{2}$ & $s$ & $C_{2}$ & $p$ \\
\texttt{0.38}\_$\mathrm{GaFeO}_{3}$ (FiM) & \texttt{33.1.1.1.L} ($^{1}m^{1}m^{1}2^{\infty m}1$) & $C_{2v}$ & $d$ & $C_{2v}$ & $p$ \\
\texttt{0.299}\_$\mathrm{Fe}_{2}\mathrm{O}_{3}$ (compensated FiM) & \texttt{33.1.1.1.L} ($^{1}m^{1}m^{1}2^{\infty m}1$) & $C_{2v}$ & $d$ & $C_{2v}$ & $p$ \\
\texttt{0.300}\_$\mathrm{Fe}_{2}\mathrm{O}_{3}$ (FiM) & \texttt{33.1.1.1.L} ($^{1}m^{1}m^{1}2^{\infty m}1$) & $C_{2v}$ & $d$ & $C_{2v}$ & $p$ \\
\textcolor{SMContrastMinus}{\texttt{1.0.57}\_$\mathrm{NdAlGe}$} (FiM) & \texttt{43.1.1.1.L} ($^{1}m^{1}m^{1}2^{\infty m}1$) & $C_{2v}$ & $d$ & $C_{2v}$ & $p$ \\
\textcolor{SMContrastMinus}{\texttt{1.0.11}\_$\mathrm{CeCoGe}_{3}$} (FiM) & \texttt{107.1.1.1.L} ($^{1}4^{1}m^{1}m^{\infty m}1$) & $C_{4v}$ & $g$ & $C_{4v}$ & $p$ \\
\textcolor{SMContrastMinus}{\texttt{1.0.29}\_$\mathrm{CeIrGe}_{3}$} (compensated FiM) & \texttt{107.1.1.1.L} ($^{1}4^{1}m^{1}m^{\infty m}1$) & $C_{4v}$ & $g$ & $C_{4v}$ & $p$ \\
\texttt{0.367}\_$\mathrm{EuCr}_{2}\mathrm{As}_{2}$ (FiM) & \texttt{119.1.1.1.L} ($^{1}\overline{4}^{1}2^{1}m^{\infty m}1$) & $D_{2d}$ & $d$ & $D_{2d}$ & $f$ \\
\end{longtable}

\begin{longtable}{@{}>{\raggedright\arraybackslash}p{63mm}>{\raggedright\arraybackslash}p{\dimexpr\linewidth-119mm-10\tabcolsep\relax}>{\centering\arraybackslash}p{12mm}>{\centering\arraybackslash}p{16mm}>{\centering\arraybackslash}p{12mm}>{\centering\arraybackslash}p{16mm}@{}}
\caption{Catalogue of AM material --- 29 structures. }\\
\toprule \textbf{Magnetic structure} & \textbf{SSG (SPG)} & \textbf{\boldmath$\mathcal P_+$} & \textbf{\boldmath$X_+$ wave} & \textbf{\boldmath$\mathcal P_-$} & \textbf{\boldmath$X_-$ wave}\\\midrule\endfirsthead
\multicolumn{6}{l}{\small\itshape Catalogue of AM continued}\\\toprule \textbf{Magnetic structure} & \textbf{SSG (SPG)} & \textbf{\boldmath$\mathcal P_+$} & \textbf{\boldmath$X_+$ wave} & \textbf{\boldmath$\mathcal P_-$} & \textbf{\boldmath$X_-$ wave}\\\midrule\endhead
\midrule\multicolumn{6}{r}{\footnotesize Continued on next page}\\\endfoot\bottomrule\endlastfoot
\textcolor{SMContrastMinus}{\texttt{0.83}\_$\mathrm{LiFeP}_{2}\mathrm{O}_{7}$} & \texttt{4.1.2.1.L} ($^{\overline{1}}2^{\infty m}1$) & $C_{2}$ & $s$ & $C_{s}$ & $p$ \\
\texttt{0.722}\_$\mathrm{Mn}_{4}\mathrm{Nb}_{2}\mathrm{O}_{9}$ & \texttt{9.1.2.1.L} ($^{\overline{1}}m^{\infty m}1$) & $C_{s}$ & $d$ & $C_{2}$ & $p$ \\
\texttt{0.303}\_$\mathrm{BaCrF}_{5}$ & \texttt{19.1.2.1.L} ($^{1}2^{\overline{1}}2^{\overline{1}}2^{\infty m}1$) & $D_{2}$ & $s$ & $C_{2v}$ & $p$ \\
\texttt{1.0.48}\_$\mathrm{MnSe}_{2}$ & \texttt{29.1.2.3.L} ($^{\overline{1}}m^{\overline{1}}m^{1}2^{\infty m}1$) & $C_{2v}$ & $d$ & $D_{2}$ & $f$ \\
\texttt{0.241}\_$\mathrm{Y}_{2}\mathrm{Cu}_{2}\mathrm{O}_{5}$ & \texttt{33.1.2.2.L} ($^{1}m^{\overline{1}}m^{\overline{1}}2^{\infty m}1$) & $C_{2v}$ & $d$ & $C_{2v}$ & $p$ \\
\texttt{0.254}\_$[\mathrm{C}(\mathrm{ND}_{2})_{3}]\mathrm{Cu}(\mathrm{DCOO})_{3}$ & \texttt{33.1.2.2.L} ($^{1}m^{\overline{1}}m^{\overline{1}}2^{\infty m}1$) & $C_{2v}$ & $d$ & $C_{2v}$ & $p$ \\
\textcolor{SMContrastMinus}{\texttt{0.255}\_$[\mathrm{C}(\mathrm{ND}_{2})_{3}]\mathrm{Cu}(\mathrm{DCOO})_{3}$} & \texttt{33.1.2.2.L} ($^{1}m^{\overline{1}}m^{\overline{1}}2^{\infty m}1$) & $C_{2v}$ & $d$ & $C_{2v}$ & $p$ \\
\texttt{0.999}\_$\mathrm{Fe}_{4}\mathrm{O}_{5}$ & \texttt{36.1.2.2.L} ($^{1}m^{\overline{1}}m^{\overline{1}}2^{\infty m}1$) & $C_{2v}$ & $d$ & $C_{2v}$ & $p$ \\
\end{longtable}

\begin{longtable}{@{}>{\raggedright\arraybackslash}p{63mm}>{\raggedright\arraybackslash}p{\dimexpr\linewidth-119mm-10\tabcolsep\relax}>{\centering\arraybackslash}p{12mm}>{\centering\arraybackslash}p{16mm}>{\centering\arraybackslash}p{12mm}>{\centering\arraybackslash}p{16mm}@{}}
\caption{Catalogue of $\tau \varTheta$-AFM --- 80 structures.}\\
\toprule \textbf{Magnetic structure} & \textbf{SSG (SPG)} & \textbf{\boldmath$\mathcal P_+$} & \textbf{\boldmath$X_+$ wave} & \textbf{\boldmath$\mathcal P_-$} & \textbf{\boldmath$X_-$ wave}\\\midrule\endfirsthead
\multicolumn{6}{l}{\small\itshape Catalogue of $\tau \varTheta$-AFM continued}\\\toprule \textbf{Magnetic structure} & \textbf{SSG (SPG)} & \textbf{\boldmath$\mathcal P_+$} & \textbf{\boldmath$X_+$ wave} & \textbf{\boldmath$\mathcal P_-$} & \textbf{\boldmath$X_-$ wave}\\\midrule\endhead
\midrule\multicolumn{6}{r}{\footnotesize Continued on next page}\\\endfoot\bottomrule\endlastfoot
\texttt{0.965}\_$\mathrm{LuFe}_{2}\mathrm{O}_{4}$ & \texttt{1.2.1.1.L} ($^{1}1^{\infty/mm}1$) & $C_{1}$ & $s$ & $C_{i}$ & \textemdash \\
\texttt{1.32}\_$\mathrm{Lu}_{2}\mathrm{MnCoO}_{6}$ & \texttt{4.2.1.1.L} ($^{1}2^{\infty/mm}1$) & $C_{2}$ & $s$ & $C_{2h}$ & \textemdash \\
\texttt{1.64}\_$\mathrm{BaNiF}_{4}$ & \texttt{4.2.1.1.L} ($^{1}2^{\infty/mm}1$) & $C_{2}$ & $s$ & $C_{2h}$ & \textemdash \\
\texttt{1.438}\_$\mathrm{BaCoF}_{4}$ & \texttt{4.2.1.1.L} ($^{1}2^{\infty/mm}1$) & $C_{2}$ & $s$ & $C_{2h}$ & \textemdash \\
\texttt{1.100}\_$\mathrm{Cu}_{2}\mathrm{MnSnS}_{4}$ & \texttt{5.2.1.1.L} ($^{1}2^{\infty/mm}1$) & $C_{2}$ & $s$ & $C_{2h}$ & \textemdash \\
\texttt{1.440}\_$\mathrm{CrPS}_{4}$ & \texttt{5.2.1.1.L} ($^{1}2^{\infty/mm}1$) & $C_{2}$ & $s$ & $C_{2h}$ & \textemdash \\
\texttt{1.708}\_$\mathrm{CrPS}_{4}$ & \texttt{5.2.1.1.L} ($^{1}2^{\infty/mm}1$) & $C_{2}$ & $s$ & $C_{2h}$ & \textemdash \\
\texttt{1.726}\_$\mathrm{RuCl}_{3}$ & \texttt{5.2.1.1.L} ($^{1}2^{\infty/mm}1$) & $C_{2}$ & $s$ & $C_{2h}$ & \textemdash \\
\end{longtable}
\begin{longtable}{@{}>{\raggedright\arraybackslash}p{63mm}>{\raggedright\arraybackslash}p{\dimexpr\linewidth-119mm-10\tabcolsep\relax}>{\centering\arraybackslash}p{12mm}>{\centering\arraybackslash}p{16mm}>{\centering\arraybackslash}p{12mm}>{\centering\arraybackslash}p{16mm}@{}}
\caption{Catalogue of $I\varTheta$-AFM --- 202 structures.}\label{tab:chirality-202}\\
\toprule \textbf{Magnetic structure} & \textbf{SSG (SPG)} & \textbf{\boldmath$\mathcal P_+$} & \textbf{\boldmath$X_+$ wave} & \textbf{\boldmath$\mathcal P_-$} & \textbf{\boldmath$X_-$ wave}\\\midrule\endfirsthead
\multicolumn{6}{l}{\small\itshape Catalogue of $I \varTheta$-AFM continued}\\\toprule \textbf{Magnetic structure} & \textbf{SSG (SPG)} & \textbf{\boldmath$\mathcal P_+$} & \textbf{\boldmath$X_+$ wave} & \textbf{\boldmath$\mathcal P_-$} & \textbf{\boldmath$X_-$ wave}\\\midrule\endhead
\midrule\multicolumn{6}{r}{\footnotesize Continued on next page}\\\endfoot\bottomrule\endlastfoot
\texttt{0.163}\_$\mathrm{MnPS}_{3}$ & \texttt{12.1.2.2.L} ($^{1}2/^{\overline{1}}m^{\infty m}1$) & $C_{2h}$ & \textemdash & $C_{2}$ & $p$ \\
\texttt{0.444}\_$\mathrm{YbCl}_{3}$ & \texttt{12.1.2.2.L} ($^{1}2/^{\overline{1}}m^{\infty m}1$) & $C_{2h}$ & \textemdash & $C_{2}$ & $p$ \\
\texttt{0.527}\_$\mathrm{Er}_{2}\mathrm{Si}_{2}\mathrm{O}_{7}$ & \texttt{12.1.2.2.L} ($^{1}2/^{\overline{1}}m^{\infty m}1$) & $C_{2h}$ & \textemdash & $C_{2}$ & $p$ \\
\texttt{0.585}\_$\mathrm{YbCl}_{3}$ & \texttt{12.1.2.2.L} ($^{1}2/^{\overline{1}}m^{\infty m}1$) & $C_{2h}$ & \textemdash & $C_{2}$ & $p$ \\
\texttt{0.650}\_$\mathrm{Er}_{2}\mathrm{Si}_{2}\mathrm{O}_{7}$ & \texttt{12.1.2.2.L} ($^{1}2/^{\overline{1}}m^{\infty m}1$) & $C_{2h}$ & \textemdash & $C_{2}$ & $p$ \\
\texttt{0.723}\_$\mathrm{YbCl}_{3}$ & \texttt{12.1.2.2.L} ($^{1}2/^{\overline{1}}m^{\infty m}1$) & $C_{2h}$ & \textemdash & $C_{2}$ & $p$ \\
\texttt{1.0.1}\_$\mathrm{Ag}_{2}\mathrm{CrO}_{2}$ & \texttt{12.1.2.2.L} ($^{1}2/^{\overline{1}}m^{\infty m}1$) & $C_{2h}$ & \textemdash & $C_{2}$ & $p$ \\
\textcolor{SMContrastMinus}{\texttt{0.264}\_$\mathrm{Fe}_{3}(\mathrm{PO}_{4})_{2}$} & \texttt{14.1.2.1.L} ($^{\overline{1}}2/^{1}m^{\infty m}1$) & $C_{2h}$ & \textemdash & $C_{s}$ & $p$ \\
\end{longtable}
\endgroup

\clearpage

\normalsize
\SMtables{3}
\newcommand{\nvec}{\hat{\mathbf n}}
\section*{S3 Density functional theory calculations}
\addcontentsline{toc}{section}{S3 Density functional theory calculations}

\subsection*{S3.1 Methods}
\addcontentsline{toc}{subsection}{S3.1 Methods}

Noncollinear density functional theory calculations with spin-orbit coupling were performed using the Vienna Ab initio Simulation Package (VASP)~\cite{vasp} with the projector augmented-wave method~\cite{paw}. The exchange-correlation functional was treated within the generalized gradient approximation of Perdew-Burke-Ernzerhof~\cite{pbe}. On-site Coulomb interactions were included using the Dudarev DFT+\(U\) approach~\cite{dudarev}. The effective Hubbard parameters, \(U_{\mathrm{eff}}=U-J\), were set to \(4.7\) and \(0.1\) eV for the Fe \(3d\) and Cu \(3d\) orbitals in \(\mathrm{CuFeS_2}\) (MAGNDATA \#0.802), respectively~\cite{Brekke2022}, and \(3.2\) eV for the Cr \(3d\) orbitals in \(\mathrm{Cr_2O_3}\) (MAGNDATA \#0.59)~\cite{kota}. The plane-wave cutoff energy was set to \(500\) eV, and the electronic energy convergence threshold was \(10^{-6}\) eV. For these two materials, the Brillouin-zone sampling was performed using \(\Gamma\)-centered \(9\times9\times9\) \(k\)-point meshes. For each magnetic configuration, the magnetic-moment directions were initialized, and allowed to relax self-consistently without directional constraints.

Tight-binding models were constructed from the DFT bands using Wannier90~\cite{wannier}. The two chiral pseudoscalars \(X_+\) and \(X_-\) were evaluated via Wannier interpolation~\cite{urru} using WannierBerri~\cite{wannierberri}. The optical response calculations in Figs.~4c and 4g employed \(90\times90\times90\) interpolated \(k\)-point meshes (convergence tests
on \(30^3\), \(60^3\), and \(90^3\) Wannier interpolation meshes gave
closely matching spectra).
\newpage

\subsection*{S3.2 Derivation of \(X_+\) and \(X_-\)}
\addcontentsline{toc}{subsection}{S3.2 Derivation of \texorpdfstring{\(X_+\) and \(X_-\)}{X+ and X-}}

We calculate the chiral pseudoscalar through first-principles calculations of the spatial dispersion conductivity tensor (SDCT)~\cite{urru}. From the calculated SDCT, we extract two complex pseudoscalars, \(X_+(\omega,\nvec)\) and \(X_-(\omega,\nvec)\), which characterize the time-reversal-even and time-reversal-odd chiral responses, respectively.

Their derivation is as follows. For collinear magnetic materials whose MOO is denoted by \(\nvec\), the induced current density relates to the optical electric field via \(j_a(\mathbf q,\omega)=\sigma_{ab}(\mathbf q,\omega,\nvec)E_b(\mathbf q,\omega)\). Here, \(\mathbf q\) and \(\omega\) are the wavevector and angular frequency of the light, respectively. We expand the conductivity to first order in the light wavevector \(\mathbf q\):
\begin{equation}
\sigma_{ab}(\mathbf q,\omega,\nvec)
=\sigma_{ab}^{(0)}(\omega,\nvec)
+\sigma_{abc}^{(1)}(\omega,\nvec)q_c+O(q^2).
\label{eq:optical_sdct}
\end{equation}
Here, repeated Cartesian indices are summed. The coefficient \(\sigma_{abc}^{(1)}(\omega,\nvec)\) is referred to as the SDCT. It describes the leading dependence of the response on the spatial variation of the optical field, a quantity frequently used to characterize the chirality of materials. We separate the SDCT into parts that are antisymmetric and symmetric with respect to the first two indices:
\begin{equation}
\sigma_{abc}^{\mathrm A}(\omega,\nvec)
=\frac{\sigma_{abc}^{(1)}(\omega,\nvec)-\sigma_{bac}^{(1)}(\omega,\nvec)}{2},
\quad
\sigma_{abc}^{\mathrm S}(\omega,\nvec)
=\frac{\sigma_{abc}^{(1)}(\omega,\nvec)+\sigma_{bac}^{(1)}(\omega,\nvec)}{2}.
\label{eq:optical_split}
\end{equation}
By Onsager reciprocity, \(\sigma^{\mathrm A}(\omega,\nvec)\) is time-reversal-even, and \(\sigma^{\mathrm S}(\omega,\nvec)\) is time-reversal-odd.

\(X_+(\omega,\nvec)\) is expressed through the dimensionless gyration tensor \(g_{ab}(\omega,\nvec)\). We define:
\begin{equation}
g_{ab}(\omega,\nvec)=\frac{\epsilon_{acd}\sigma_{cdb}^{\mathrm A}(\omega,\nvec)}{2\epsilon_0c},
\qquad
X_+(\omega,\nvec)=\frac{1}{3}\operatorname{Tr}g(\omega,\nvec).
\label{eq:optical_xplus}
\end{equation}
Here, \(\epsilon_{acd}\) is the Levi-Civita symbol, \(\epsilon_0\) is the vacuum permittivity, and \(c\) is the speed of light. The real part of the gyration tensor, \(\operatorname{Re}g_{ab}(\omega,\nvec)\), describes natural optical rotation (the rotation of linear polarization during propagation), while its imaginary part, \(\operatorname{Im}g_{ab}(\omega,\nvec)\), is associated with circular dichroism (the difference in absorption between left- and right-circularly polarized light).~\cite{urru} Its isotropic contribution is described by \(X_+(\omega,\nvec)\). In this convention, both \(g_{ab}(\omega,\nvec)\) and \(X_+(\omega,\nvec)\) are dimensionless.

For \(X_-(\omega,\nvec)\), we extract the traceless optical magnetoelectric tensor \(\widetilde\alpha_{ab}(\omega,\nvec)\) and project it along the MOO:
\begin{equation}
\widetilde\alpha_{ab}(\omega,\nvec)
=\frac{1}{3i}\sigma_{acd}^{\mathrm S}(\omega,\nvec)\epsilon_{cdb},
\qquad
X_-(\omega,\nvec)=\hat n_a\widetilde\alpha_{ab}(\omega,\nvec)\hat n_b.
\label{eq:optical_xminus}
\end{equation}
The real part, \(\operatorname{Re}\widetilde\alpha_{ab}(\omega,\nvec)\), contributes to gyrotropic birefringence, while the imaginary part, \(\operatorname{Im}\widetilde\alpha_{ab}(\omega,\nvec)\), contributes to nonreciprocal directional dichroism (the difference in absorption for opposite propagation directions)~\cite{pozo,malashevich}. The measured response of \(X_-(\omega,\nvec)\) is determined by the MOO direction \(\nvec\), as well as the light propagation direction, polarization, and other components of the optical response. In the convention of Eq.~\eqref{eq:optical_xminus}, \(\widetilde\alpha_{ab}(\omega,\nvec)\) and \(X_-(\omega,\nvec)\) are measured in siemens (S). Thus, we have obtained the optical chiral pseudoscalars, \(X_+(\omega,\nvec)\) and \(X_-(\omega,\nvec)\), which will be calculated and analyzed in the following.
\newpage

\subsection*{S3.3 Verification of the SSG dependence for the chirality texture in CaOFeS and MnS$_2$}
\addcontentsline{toc}{subsection}{S3.3 SSG dependence of the chirality texture in CaOFeS and \texorpdfstring{MnS$_2$}{MnS2}}

To test the distinction described in S1.5, we compare the chirality textures
obtained from the symmetry group \(G_d\) of the paramagnetic phase with those
obtained from the SSG of the magnetically ordered phase. We perform this comparison
for two \(\tau\varTheta\)-collinear magnets, CaOFeS (MAGNDATA \#1.472) and
MnS$_2$ (MAGNDATA \#1.18).

We used \(U_{\mathrm{eff}}=4.0\)~eV for the Fe \(3d\) orbitals in CaOFeS
and \(3.9\)~eV for the Mn \(3d\) orbitals in \(\mathrm{MnS_2}\).
The self-consistent calculations used \(4\times8\times2\) and
\(5\times3\times5\) \(k\)-point meshes for CaOFeS and \(\mathrm{MnS_2}\),
respectively.
For both materials, we calculate
\(X_+=\operatorname{Tr}g/3\) along the \(n_z=0\) plane of the MOO
sphere, \(\hat{\boldsymbol n}=(\cos\theta,\sin\theta,0)\), with \(\theta\) measured clockwise
from \(+x\) toward \(+y\).
Since convergence tests
on \(30^3\), \(60^3\), and \(90^3\) Wannier interpolation meshes gave
closely matching spectra for \(\mathrm{Cr_2O_3}\) and \(\mathrm{CuFeS_2}\), we used
the \(30\times30\times30\) interpolation k-mesh to calculate the \(X_+\) in CaOFeS
and \(\mathrm{MnS_2}\) (Figs.~S5 and S6).

\par
\begin{figure}[htbp]
  \centering
  \includegraphics[width=\linewidth]{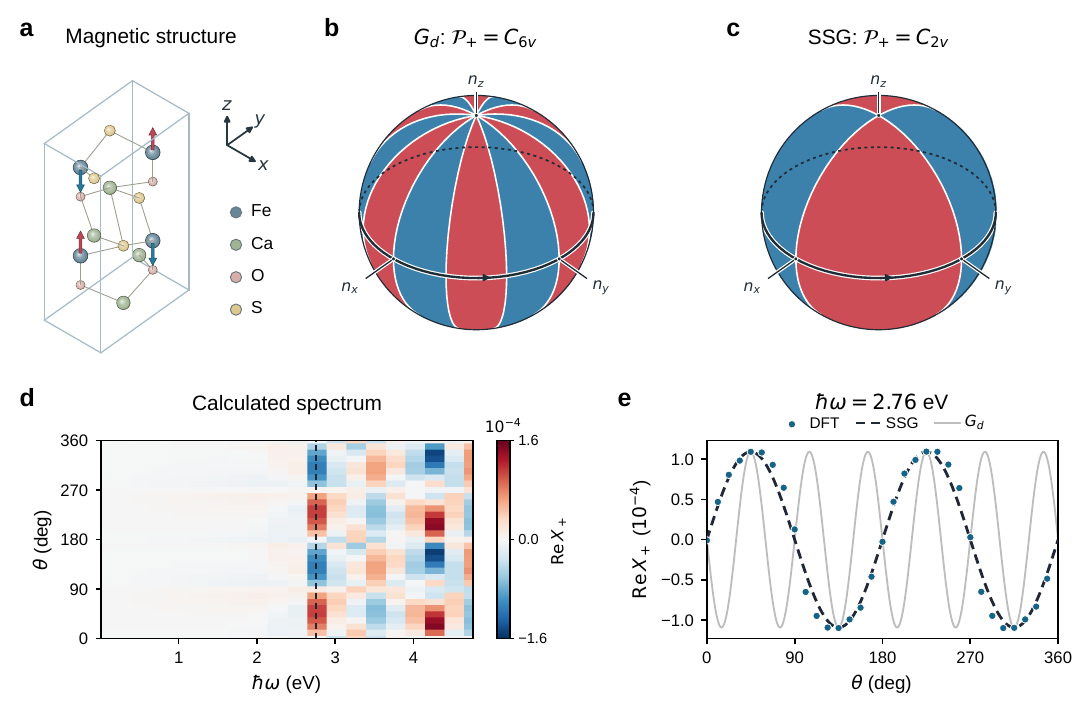}
  \caption{\textbf{\(X_+\) chirality texture in CaOFeS.}
  \textbf{a}, Magnetic structure with the collinear magnetic order of Fe aligned with
  \(\hat{\boldsymbol n}=\hat{\boldsymbol z}\).
  \textbf{b,c}, Spherical maps of \(\mathcal P_+=C_{6v}\) for \(G_d\) (b) and \(\mathcal P_+=C_{2v}\)
  for the SSG (c).
  Red and blue indicate positive and negative values of \(X_+\), and white lines denote zeros.
  The black equator marks the calculated \(n_z=0\) plane.
  \textbf{d}, Calculated \(\mathrm{Re}\,X_+\) versus photon energy
  \(\hbar\omega\) and MOO angle \(\theta\).
  \textbf{e}, The DFT results at \(2.76\)~eV follow the SSG prediction
  \(A_2\sin 2\theta\) (dashed). The \(G_d\) prediction is shown in light grey.}
  \label{fig:caofes-texture}
\end{figure}

\smallskip\noindent\textbf{CaOFeS (MAGNDATA \#1.472).}
The paramagnetic phase has \(G_d=P6_3mc1'\), and the corresponding \(\mathcal P_+=C_{6v}\)
gives a lowest-order term in the \(n_z=0\) plane proportional to \(\sin 6\theta\).
However, after adding the collinear magnetic order of the Fe atoms, the \(6_3^+\) screw
in \(G_d\) maps the propagation vector \(\boldsymbol{k}=(1/2,1/2,0)\)~\cite{Jin2015CaOFeS}
to a distinct arm of its star, \(\boldsymbol{k}'=(1/2,0,0)\), and thus changes the magnetic
pattern. By contrast, those operations that do not change this pattern but only reorient
the MOO form the corresponding SSG \texttt{36.2.1.2.L},
giving \(\mathcal P_+=C_{2v}\) and the corresponding lowest-order term
\(n_xn_y=\tfrac12\sin 2\theta\).
At the second response peak, \(\hbar\omega=2.76\)~eV, the calculated
\(\mathrm{Re}\,X_+\) exhibits four alternating lobes (two positive and two negative)
over a full circle, following the \(\sin 2\theta\) dependence predicted by the SSG
(Fig.~\ref{fig:caofes-texture}d,e).
Using the SSG symmetry therefore yields the
correct leading term of the \(X_+\) chirality texture, lowering it from sixth
order (\(i\)-wave) to second order (\(d\)-wave).

\newpage

\par
\begin{figure}[htbp]
  \centering
  \includegraphics[width=\linewidth]{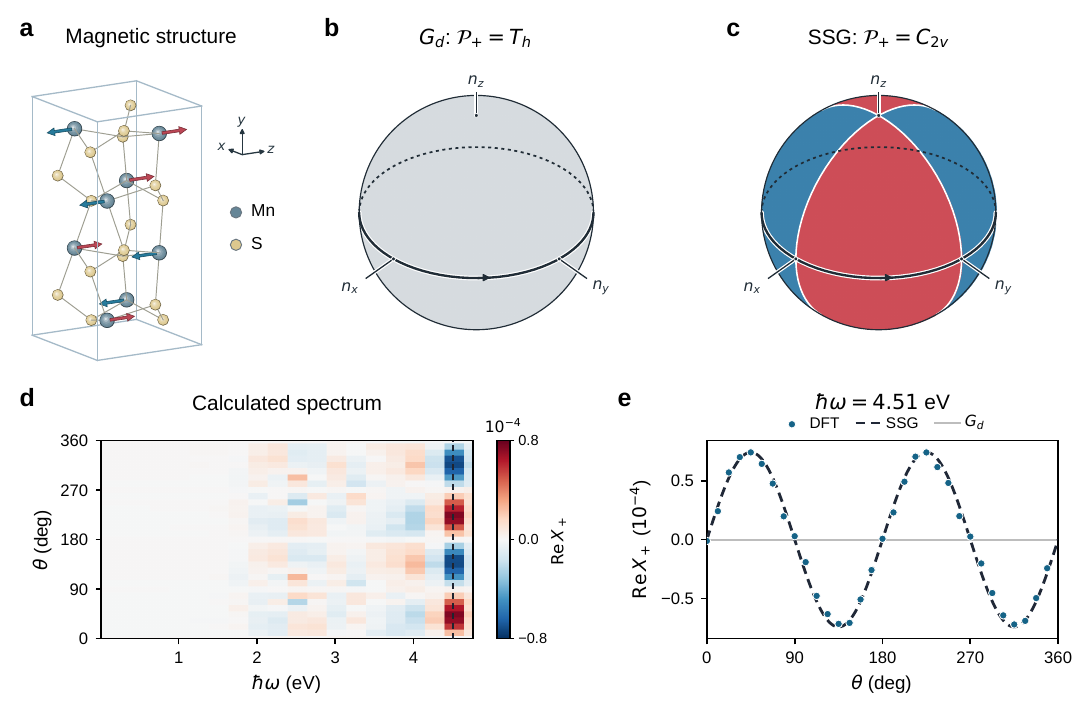}
  \caption{\textbf{\(X_+\) chirality texture in MnS$_2$.}
  \textbf{a}, Magnetic structure with the collinear magnetic order of Mn aligned with
  \(\hat{\boldsymbol n}=\hat{\boldsymbol z}\).
  \textbf{b,c}, Spherical maps of \(\mathcal P_+=T_h\) for \(G_d\) (b) and \(\mathcal P_+=C_{2v}\)
  for the SSG (c). Grey denotes \(X_+=0\) at every MOO.
  \textbf{d}, Calculated \(\mathrm{Re}\,X_+\) versus \(\hbar\omega\) and \(\theta\).
  \textbf{e}, The DFT results at \(4.51\)~eV follow the SSG prediction
  \(A_2\sin 2\theta\) (dashed). The light-grey line gives the \(G_d\) prediction, \(X_+=0\).}
  \label{fig:mns2-texture}
\end{figure}

\smallskip\noindent\textbf{MnS$_2$ (MAGNDATA \#1.18).}
The paramagnetic phase has \(G_d=Pa\bar{3}1'\), giving \(\mathcal P_+=T_h\).
The spatial inversion \(I\) in \(G_d\) would act as \(-I_0\) in \(\mathcal P_+\),
which would require \(X_+=0\) for every MOO. However, in the reported magnetic configuration
of MnS$_2$ (MAGNDATA \#1.18)~\cite{Corliss1958MnS2}, the magnetically ordered phase has
SSG \texttt{29.2.1.2.L}, giving \(\mathcal P_+=C_{2v}\).
Therefore, the spatial inversion \(I\) is broken in the SSG after introducing collinear
magnetic order, allowing a nonzero chirality texture \(X_+\propto n_xn_y\) at lowest order.
The optical data also verify the angular dependence of the magnetically ordered structure.
At response peak\(\hbar\omega=4.51\)~eV, the calculated \(\mathrm{Re}\,X_+\) is nonzero and follows
the \(\sin 2\theta\) dependence predicted by the SSG in the \(n_z=0\) plane
(Fig.~\ref{fig:mns2-texture}d,e).

\clearpage

\clearpage

\normalsize
\SMtables[-1]{4}
\section*{S4 Tabulation of Wyckoff MOOs and the tensor properties of their SMEs for 1421 collinear SSGs}
\addcontentsline{toc}{section}{S4 Tabulation of Wyckoff MOOs and the tensor properties of their SMEs for 1421 collinear SSGs}

As shown in Sec.~S1, for an SSG operation $\{S\|R|\tau\}$, only the spin and
spatial point operations $S$ and $R$ enter the transformation of the MOO
$\boldsymbol{n}$. The Wyckoff MOO classification of the 1,421 collinear SSGs
therefore reduces to that of the 122 collinear SPGs. However, the 1,421 SSG
operations do not all share the same Cartesian setting: two SSGs whose point
parts correspond to the same abstract SPG may nevertheless be realized in
different Cartesian coordinate systems. Retaining the settings of the tabulated
SSGs therefore yields 158 distinct tables.
Table~\ref{tab:point-group-operation-matrices} lists the Cartesian matrices
of the spatial operations $R$ used below.

\par\smallskip
\textbf{Mult.\ and Letter.}
A Wyckoff MOO label consists of a multiplicity and a letter. The number
preceding the letter counts the distinct symmetry-equivalent orientations
generated from the representative orientation $\boldsymbol n_1$. Letters are
assigned in order of nondecreasing multiplicity and distinguish Wyckoff MOOs
even when their multiplicities coincide.

\par\smallskip
\textbf{MPG of $\boldsymbol n_1$.}
This column gives the MPG of the MSG at
$\boldsymbol{n}_1$ (the orientation in the first row of each Wyckoff MOO).
We write these operations using the SPG operations $\{S\parallel R\}$,
leaving implicit an $SO(2)$ spin rotation about $\boldsymbol{n}_1$.
As shown in Sec.~S1, its angle is chosen so that the spin part of the
oriented operation $g^{W_1}$ equals $\det(S)\det(R)R$.
For example, in class $2a$ of \texttt{3.1.2.1.L}, $\boldsymbol{n}_1=\hat{\boldsymbol{y}}$.
The entry $\{\Theta\parallel C_{2y}\}$ represents $2_y'$, whose spin action
$\Theta C_{2y}$ includes the omitted $\pi$ rotation about $\hat{\boldsymbol{y}}$.

\par\smallskip
\textbf{Coset representative and Equivalent MOOs.}
The coset representative column uses the same SSG operation and the same
implicit $SO(2)$ spin rotation as the MPG column. Each row gives a
representative $Q_g$ of a left coset of $\widetilde{H}_{\boldsymbol{n}_1}$
in $\widetilde{\mathcal{Q}}$. The equivalent MOO on the same row follows
from the action of $Q_g$,
\[
 \boldsymbol{n}_j=Q_g\boldsymbol{n}_1,\qquad
 Q_g=S_{33}\det(S)\det(R)R .
\]
Here $S_{33}=\pm1$ specifies whether $S$ preserves or reverses the
reference spin axis.

\par\smallskip
\textbf{\boldmath $X_+$, $X_-$, $\boldsymbol{P}$ and $\boldsymbol{M}$.}
The last four columns give the tensorial forms at the orientation listed on
the same row. The chiral pseudoscalars $X_+$ and $X_-$ have rank zero, and the
electric polarization $\boldsymbol{P}$ and magnetization $\boldsymbol{M}$
have rank one. In Jahn symbol notation, $V$ denotes a polar vector, $e$
contributes a factor $\det(R)$, and $a$ contributes a minus sign under time
reversal. For an SSG operation $g$, the time-reversal
factor is $\det(S)$.
With inversion and time-reversal parities $\eta_I$ and $\eta_\Theta$,
respectively, the rank-$m$ transformation law of Sec.~S1.2 reads
\[
 T_m(Q\circ W)=
 \eta_I^{\frac{\det(R)-1}{2}}
 \eta_\Theta^{\frac{\det(S)-1}{2}}
 [\det(R)R]^{\otimes m} T_m(W).
\]
For $\boldsymbol{n}'=Q_g\boldsymbol{n}$, this gives
\[
\begin{array}{lcccc@{\qquad}l}
\hline
\text{Quantity} & \text{Jahn symbol} & m & \eta_I & \eta_\Theta & \text{Value at }\boldsymbol{n}' \\
\hline
 X_+ & e   & 0 & -1 & +1 & \det(R)\,X_+(\boldsymbol{n}) \\
 X_- & ae  & 0 & -1 & -1 & \det(S)\det(R)\,X_-(\boldsymbol{n}) \\
 \boldsymbol{P} & V & 1 & -1 & +1 & R\,\boldsymbol{P}(\boldsymbol{n}) \\
 \boldsymbol{M} & aeV & 1 & +1 & -1 & \det(S)\det(R)R\,\boldsymbol{M}(\boldsymbol{n}) \\
\hline
\end{array}
\]
We first impose these relations for the MPG at $\boldsymbol{n}_1$ to determine
which pseudoscalars can be nonzero and which Cartesian components of the
vectors are independent. Applying the operation to each row then gives the
signs and components at the corresponding SME. Within each orbit, $A$ and $B$
denote the independent pseudoscalar amplitudes, and $P_i$ and $M_i$ are the
independent parameters of the Cartesian components of $\boldsymbol{P}$ and
$\boldsymbol{M}$, respectively. $\boldsymbol{M}$ and the anomalous hall conductivity (AHC) $\boldsymbol{\sigma}$ are both axial vectors (Jahn symbol
$aeV$) and hence obey the same symmetry form. Consequently, the form obtained
below for $\boldsymbol{M}$ at $\boldsymbol{n}$ applies equally to the AHC,
with $M_i$ replaced by $\sigma_i$.

\begingroup
\begin{landscape}

\par\medskip
\begingroup
\fontsize{8}{10}\selectfont
\setlength{\tabcolsep}{2pt}
\setlength{\arraycolsep}{2pt}
\setlength{\LTleft}{\fill}
\setlength{\LTright}{\fill}
\setlength{\LTcapwidth}{\linewidth}
\captionsetup[longtable]{font=small,labelfont=bf,labelsep=period,justification=raggedright,singlelinecheck=false}
\begin{longtable}{@{}*{6}{cc}@{}}
\caption{Matrix representations of the 64 point group operations in Cartesian coordinates.}\label{tab:point-group-operation-matrices}\\
\hline
\textbf{Operation} & \textbf{Matrix} & \textbf{Operation} & \textbf{Matrix} & \textbf{Operation} & \textbf{Matrix} & \textbf{Operation} & \textbf{Matrix} & \textbf{Operation} & \textbf{Matrix} & \textbf{Operation} & \textbf{Matrix} \\ \hline
\endfirsthead
\multicolumn{12}{l}{\tablename~\thetable\ (continued)}\\
\hline
\textbf{Operation} & \textbf{Matrix} & \textbf{Operation} & \textbf{Matrix} & \textbf{Operation} & \textbf{Matrix} & \textbf{Operation} & \textbf{Matrix} & \textbf{Operation} & \textbf{Matrix} & \textbf{Operation} & \textbf{Matrix} \\ \hline
\endhead
\hline\endfoot
\hline\endlastfoot
\(E\) & \(\begin{pmatrix}1 & 0 & 0\\0 & 1 & 0\\0 & 0 & 1\end{pmatrix}\) & \(C_{2x}\) & \(\begin{pmatrix}1 & 0 & 0\\0 & -1 & 0\\0 & 0 & -1\end{pmatrix}\) & \(C_{2y}\) & \(\begin{pmatrix}-1 & 0 & 0\\0 & 1 & 0\\0 & 0 & -1\end{pmatrix}\) & \(C_{2z}\) & \(\begin{pmatrix}-1 & 0 & 0\\0 & -1 & 0\\0 & 0 & 1\end{pmatrix}\) & \(C_{31}^{+}\) & \(\begin{pmatrix}0 & 0 & 1\\1 & 0 & 0\\0 & 1 & 0\end{pmatrix}\) & \(C_{32}^{+}\) & \(\begin{pmatrix}0 & 0 & -1\\1 & 0 & 0\\0 & -1 & 0\end{pmatrix}\) \\ \noalign{\vskip2pt}
\(C_{33}^{+}\) & \(\begin{pmatrix}0 & 0 & -1\\-1 & 0 & 0\\0 & 1 & 0\end{pmatrix}\) & \(C_{34}^{+}\) & \(\begin{pmatrix}0 & 0 & 1\\-1 & 0 & 0\\0 & -1 & 0\end{pmatrix}\) & \(C_{31}^{-}\) & \(\begin{pmatrix}0 & 1 & 0\\0 & 0 & 1\\1 & 0 & 0\end{pmatrix}\) & \(C_{32}^{-}\) & \(\begin{pmatrix}0 & 1 & 0\\0 & 0 & -1\\-1 & 0 & 0\end{pmatrix}\) & \(C_{33}^{-}\) & \(\begin{pmatrix}0 & -1 & 0\\0 & 0 & 1\\-1 & 0 & 0\end{pmatrix}\) & \(C_{34}^{-}\) & \(\begin{pmatrix}0 & -1 & 0\\0 & 0 & -1\\1 & 0 & 0\end{pmatrix}\) \\ \noalign{\vskip2pt}
\(I\) & \(\begin{pmatrix}-1 & 0 & 0\\0 & -1 & 0\\0 & 0 & -1\end{pmatrix}\) & \(\sigma_{x}\) & \(\begin{pmatrix}-1 & 0 & 0\\0 & 1 & 0\\0 & 0 & 1\end{pmatrix}\) & \(\sigma_{y}\) & \(\begin{pmatrix}1 & 0 & 0\\0 & -1 & 0\\0 & 0 & 1\end{pmatrix}\) & \(\sigma_{z}\) & \(\begin{pmatrix}1 & 0 & 0\\0 & 1 & 0\\0 & 0 & -1\end{pmatrix}\) & \(S_{61}^{-}\) & \(\begin{pmatrix}0 & 0 & -1\\-1 & 0 & 0\\0 & -1 & 0\end{pmatrix}\) & \(S_{62}^{-}\) & \(\begin{pmatrix}0 & 0 & 1\\-1 & 0 & 0\\0 & 1 & 0\end{pmatrix}\) \\ \noalign{\vskip2pt}
\(S_{63}^{-}\) & \(\begin{pmatrix}0 & 0 & 1\\1 & 0 & 0\\0 & -1 & 0\end{pmatrix}\) & \(S_{64}^{-}\) & \(\begin{pmatrix}0 & 0 & -1\\1 & 0 & 0\\0 & 1 & 0\end{pmatrix}\) & \(S_{61}^{+}\) & \(\begin{pmatrix}0 & -1 & 0\\0 & 0 & -1\\-1 & 0 & 0\end{pmatrix}\) & \(S_{62}^{+}\) & \(\begin{pmatrix}0 & -1 & 0\\0 & 0 & 1\\1 & 0 & 0\end{pmatrix}\) & \(S_{63}^{+}\) & \(\begin{pmatrix}0 & 1 & 0\\0 & 0 & -1\\1 & 0 & 0\end{pmatrix}\) & \(S_{64}^{+}\) & \(\begin{pmatrix}0 & 1 & 0\\0 & 0 & 1\\-1 & 0 & 0\end{pmatrix}\) \\ \noalign{\vskip2pt}
\(C_{4x}^{+}\) & \(\begin{pmatrix}1 & 0 & 0\\0 & 0 & -1\\0 & 1 & 0\end{pmatrix}\) & \(C_{4y}^{+}\) & \(\begin{pmatrix}0 & 0 & 1\\0 & 1 & 0\\-1 & 0 & 0\end{pmatrix}\) & \(C_{4z}^{+}\) & \(\begin{pmatrix}0 & -1 & 0\\1 & 0 & 0\\0 & 0 & 1\end{pmatrix}\) & \(C_{4x}^{-}\) & \(\begin{pmatrix}1 & 0 & 0\\0 & 0 & 1\\0 & -1 & 0\end{pmatrix}\) & \(C_{4y}^{-}\) & \(\begin{pmatrix}0 & 0 & -1\\0 & 1 & 0\\1 & 0 & 0\end{pmatrix}\) & \(C_{4z}^{-}\) & \(\begin{pmatrix}0 & 1 & 0\\-1 & 0 & 0\\0 & 0 & 1\end{pmatrix}\) \\ \noalign{\vskip2pt}
\(C_{2a}\) & \(\begin{pmatrix}0 & 1 & 0\\1 & 0 & 0\\0 & 0 & -1\end{pmatrix}\) & \(C_{2b}\) & \(\begin{pmatrix}0 & -1 & 0\\-1 & 0 & 0\\0 & 0 & -1\end{pmatrix}\) & \(C_{2c}\) & \(\begin{pmatrix}0 & 0 & 1\\0 & -1 & 0\\1 & 0 & 0\end{pmatrix}\) & \(C_{2d}\) & \(\begin{pmatrix}-1 & 0 & 0\\0 & 0 & 1\\0 & 1 & 0\end{pmatrix}\) & \(C_{2e}\) & \(\begin{pmatrix}0 & 0 & -1\\0 & -1 & 0\\-1 & 0 & 0\end{pmatrix}\) & \(C_{2f}\) & \(\begin{pmatrix}-1 & 0 & 0\\0 & 0 & -1\\0 & -1 & 0\end{pmatrix}\) \\ \noalign{\vskip2pt}
\(S_{4x}^{-}\) & \(\begin{pmatrix}-1 & 0 & 0\\0 & 0 & 1\\0 & -1 & 0\end{pmatrix}\) & \(S_{4y}^{-}\) & \(\begin{pmatrix}0 & 0 & -1\\0 & -1 & 0\\1 & 0 & 0\end{pmatrix}\) & \(S_{4z}^{-}\) & \(\begin{pmatrix}0 & 1 & 0\\-1 & 0 & 0\\0 & 0 & -1\end{pmatrix}\) & \(S_{4x}^{+}\) & \(\begin{pmatrix}-1 & 0 & 0\\0 & 0 & -1\\0 & 1 & 0\end{pmatrix}\) & \(S_{4y}^{+}\) & \(\begin{pmatrix}0 & 0 & 1\\0 & -1 & 0\\-1 & 0 & 0\end{pmatrix}\) & \(S_{4z}^{+}\) & \(\begin{pmatrix}0 & -1 & 0\\1 & 0 & 0\\0 & 0 & -1\end{pmatrix}\) \\ \noalign{\vskip2pt}
\(\sigma_{da}\) & \(\begin{pmatrix}0 & -1 & 0\\-1 & 0 & 0\\0 & 0 & 1\end{pmatrix}\) & \(\sigma_{db}\) & \(\begin{pmatrix}0 & 1 & 0\\1 & 0 & 0\\0 & 0 & 1\end{pmatrix}\) & \(\sigma_{dc}\) & \(\begin{pmatrix}0 & 0 & -1\\0 & 1 & 0\\-1 & 0 & 0\end{pmatrix}\) & \(\sigma_{dd}\) & \(\begin{pmatrix}1 & 0 & 0\\0 & 0 & -1\\0 & -1 & 0\end{pmatrix}\) & \(\sigma_{de}\) & \(\begin{pmatrix}0 & 0 & 1\\0 & 1 & 0\\1 & 0 & 0\end{pmatrix}\) & \(\sigma_{df}\) & \(\begin{pmatrix}1 & 0 & 0\\0 & 0 & 1\\0 & 1 & 0\end{pmatrix}\) \\ \noalign{\vskip2pt}
\(C_{6}^{+}\) & \(\begin{pmatrix}\tfrac{1}{2} & -\tfrac{\sqrt{3}}{2} & 0\\\tfrac{\sqrt{3}}{2} & \tfrac{1}{2} & 0\\0 & 0 & 1\end{pmatrix}\) & \(C_{3}^{+}\) & \(\begin{pmatrix}-\tfrac{1}{2} & -\tfrac{\sqrt{3}}{2} & 0\\\tfrac{\sqrt{3}}{2} & -\tfrac{1}{2} & 0\\0 & 0 & 1\end{pmatrix}\) & \(C_{3}^{-}\) & \(\begin{pmatrix}-\tfrac{1}{2} & \tfrac{\sqrt{3}}{2} & 0\\-\tfrac{\sqrt{3}}{2} & -\tfrac{1}{2} & 0\\0 & 0 & 1\end{pmatrix}\) & \(C_{6}^{-}\) & \(\begin{pmatrix}\tfrac{1}{2} & \tfrac{\sqrt{3}}{2} & 0\\-\tfrac{\sqrt{3}}{2} & \tfrac{1}{2} & 0\\0 & 0 & 1\end{pmatrix}\) & \(C_{22}^{'}\) & \(\begin{pmatrix}-\tfrac{1}{2} & -\tfrac{\sqrt{3}}{2} & 0\\-\tfrac{\sqrt{3}}{2} & \tfrac{1}{2} & 0\\0 & 0 & -1\end{pmatrix}\) & \(C_{23}^{'}\) & \(\begin{pmatrix}-\tfrac{1}{2} & \tfrac{\sqrt{3}}{2} & 0\\\tfrac{\sqrt{3}}{2} & \tfrac{1}{2} & 0\\0 & 0 & -1\end{pmatrix}\) \\ \noalign{\vskip2pt}
\(C_{22}^{''}\) & \(\begin{pmatrix}\tfrac{1}{2} & \tfrac{\sqrt{3}}{2} & 0\\\tfrac{\sqrt{3}}{2} & -\tfrac{1}{2} & 0\\0 & 0 & -1\end{pmatrix}\) & \(C_{23}^{''}\) & \(\begin{pmatrix}\tfrac{1}{2} & -\tfrac{\sqrt{3}}{2} & 0\\-\tfrac{\sqrt{3}}{2} & -\tfrac{1}{2} & 0\\0 & 0 & -1\end{pmatrix}\) & \(S_{3}^{-}\) & \(\begin{pmatrix}-\tfrac{1}{2} & \tfrac{\sqrt{3}}{2} & 0\\-\tfrac{\sqrt{3}}{2} & -\tfrac{1}{2} & 0\\0 & 0 & -1\end{pmatrix}\) & \(S_{6}^{-}\) & \(\begin{pmatrix}\tfrac{1}{2} & \tfrac{\sqrt{3}}{2} & 0\\-\tfrac{\sqrt{3}}{2} & \tfrac{1}{2} & 0\\0 & 0 & -1\end{pmatrix}\) & \(S_{6}^{+}\) & \(\begin{pmatrix}\tfrac{1}{2} & -\tfrac{\sqrt{3}}{2} & 0\\\tfrac{\sqrt{3}}{2} & \tfrac{1}{2} & 0\\0 & 0 & -1\end{pmatrix}\) & \(S_{3}^{+}\) & \(\begin{pmatrix}-\tfrac{1}{2} & -\tfrac{\sqrt{3}}{2} & 0\\\tfrac{\sqrt{3}}{2} & -\tfrac{1}{2} & 0\\0 & 0 & -1\end{pmatrix}\) \\ \noalign{\vskip2pt}
\(\sigma_{d2}\) & \(\begin{pmatrix}\tfrac{1}{2} & \tfrac{\sqrt{3}}{2} & 0\\\tfrac{\sqrt{3}}{2} & -\tfrac{1}{2} & 0\\0 & 0 & 1\end{pmatrix}\) & \(\sigma_{d3}\) & \(\begin{pmatrix}\tfrac{1}{2} & -\tfrac{\sqrt{3}}{2} & 0\\-\tfrac{\sqrt{3}}{2} & -\tfrac{1}{2} & 0\\0 & 0 & 1\end{pmatrix}\) & \(\sigma_{v2}\) & \(\begin{pmatrix}-\tfrac{1}{2} & -\tfrac{\sqrt{3}}{2} & 0\\-\tfrac{\sqrt{3}}{2} & \tfrac{1}{2} & 0\\0 & 0 & 1\end{pmatrix}\) & \(\sigma_{v3}\) & \(\begin{pmatrix}-\tfrac{1}{2} & \tfrac{\sqrt{3}}{2} & 0\\\tfrac{\sqrt{3}}{2} & \tfrac{1}{2} & 0\\0 & 0 & 1\end{pmatrix}\) &  &  &  &  \\
\end{longtable}
\endgroup

\clearpage
\newlength{\MOOJointWidth}
\setlength{\MOOJointWidth}{\linewidth}
\fontsize{9}{11}\selectfont
\captionsetup{font=small,labelfont=bf,labelsep=period,
  justification=raggedright,singlelinecheck=false,skip=3pt}
\ExplSyntaxOn
\seq_new:N \l_mooj_rows_seq
\tl_new:N \l_mooj_multiplicity_tl
\tl_new:N \l_mooj_letter_tl
\tl_new:N \l_mooj_group_tl
\box_new:N \l_mooj_header_box
\box_new:N \l_mooj_prefix_box
\box_new:N \l_mooj_fragment_box
\box_new:N \l_mooj_math_box
\box_new:N \l_mooj_rows_box
\dim_new:N \l_mooj_available_dim
\dim_new:N \l_mooj_fragment_dim
\dim_new:N \l_mooj_cell_dim
\int_new:N \l_mooj_first_int
\int_new:N \l_mooj_last_int
\int_new:N \l_mooj_total_int
\int_new:N \l_mooj_lower_int
\int_new:N \l_mooj_upper_int
\int_new:N \l_mooj_middle_int
\int_new:N \l_mooj_take_int

\cs_new_protected:Npn \mooj_cell:nn #1#2
  {
    \dim_set:Nn \l_mooj_cell_dim {#1\MOOJointWidth - 4pt}
    \hbox_set:Nn \l_mooj_math_box {#2}
    \hbox_to_wd:nn {#1\MOOJointWidth}
      {
        \hss
        \dim_compare:nNnTF {\box_wd:N \l_mooj_math_box} > {\l_mooj_cell_dim}
          {\resizebox{\l_mooj_cell_dim}{!}{\box_use:N \l_mooj_math_box}}
          {\box_use:N \l_mooj_math_box}
        \hss
      }
  }
\cs_new_protected:Npn \mooj_divider:
  {\vrule width .3pt \kern-.3pt}
\vbox_set:Nn \l_mooj_header_box
  {
    \hrule height .7pt
    \vskip2pt
    \hbox{
      \bfseries\rule[-3pt]{0pt}{12pt}
      \mooj_cell:nn{.039}{Mult.}
      \mooj_cell:nn{.042}{Letter}
      \mooj_cell:nn{.227}{MPG~of~$\boldsymbol{n}\sb{1}$}
      \hbox_to_wd:nn {.093\MOOJointWidth}{\hss Coset~representative\hss}
      \mooj_cell:nn{.182}{Equivalent~MOOs}
      \mooj_divider:
      \mooj_cell:nn{.034}{$\boldsymbol{X}\sb{+}$}
      \mooj_cell:nn{.034}{$\boldsymbol{X}\sb{-}$}
      \mooj_cell:nn{.165}{$\boldsymbol P$}
      \mooj_cell:nn{.184}{$\boldsymbol M$}
    }
    \vskip2pt
    \hrule height .4pt
  }
\cs_new_protected:Npn \MOOJointTable #1#2
  {
    \par
    \vbox_set:Nn \l_mooj_prefix_box
      {
        \hsize=\MOOJointWidth \parindent=0pt \parskip=0pt
        \captionsetup{type=table,position=top}
        \setlength{\abovecaptionskip}{0pt}
        \caption{#1}\clist_map_inline:nn {#2}{\label{##1}}
        \par\nointerlineskip\box_use:N\l_mooj_header_box
      }
  }
\cs_new_protected:Npn \mooj_typeset_row:nnnnnn #1#2#3#4#5#6
  {
    \hbox{
      \rule[-3.5pt]{0pt}{13pt}
      \mooj_cell:nn{.093}{\(#1\)}
      \mooj_cell:nn{.182}{\(#2\)}
      \mooj_cell:nn{.034}{\(#3\)}
      \mooj_cell:nn{.034}{\(#4\)}
      \mooj_cell:nn{.165}{\(#5\)}
      \mooj_cell:nn{.184}{\(#6\)}
    }
    \kern1pt
  }
\cs_new_protected:Npn \MOOJointRow #1#2#3#4#5#6
  {\seq_put_right:Nn \l_mooj_rows_seq {\mooj_typeset_row:nnnnnn{#1}{#2}{#3}{#4}{#5}{#6}}}
\cs_new_protected:Npn \mooj_build_fragment:n #1
  {
    \int_set:Nn \l_mooj_last_int {#1}
    \vbox_set:Nn \l_mooj_rows_box
      {
        \offinterlineskip
        \int_step_inline:nnn {\l_mooj_first_int}{\l_mooj_last_int}
          {\seq_item:Nn \l_mooj_rows_seq {##1}}
      }
    \vbox_set:Nn \l_mooj_fragment_box
      {
        \offinterlineskip
        \box_if_empty:NF \l_mooj_prefix_box {\box_use:N \l_mooj_prefix_box}
        \vskip2pt
        \hbox{
          \mooj_cell:nn{.039}{\tl_use:N\l_mooj_multiplicity_tl}
          \mooj_cell:nn{.042}{\(\tl_use:N\l_mooj_letter_tl\)}
          \hbox_to_wd:nn {.227\MOOJointWidth}{
            \hss\parbox[c]{\dimexpr.227\MOOJointWidth-6pt\relax}
              {\centering\tl_use:N\l_mooj_group_tl\par}\hss}
          \kern\dimexpr.093\MOOJointWidth+.182\MOOJointWidth\relax
          \mooj_divider:
          \kern-\dimexpr.093\MOOJointWidth+.182\MOOJointWidth\relax
          \(\vcenter{\box_use:N \l_mooj_rows_box}\)
        }
        \vskip2pt
        \hrule height .3pt
      }
    \dim_set:Nn \l_mooj_fragment_dim
      {\box_ht:N \l_mooj_fragment_box+\box_dp:N \l_mooj_fragment_box}
  }
\cs_new_protected:Npn \mooj_place_fragment:
  {
    \par\nointerlineskip\box_use_drop:N \l_mooj_fragment_box\penalty0
    \box_clear:N \l_mooj_prefix_box
  }
\cs_new_protected:Npn \mooj_next_page:
  {
    \par\newpage
    \box_if_empty:NT \l_mooj_prefix_box
      {
        \vbox_set:Nn \l_mooj_prefix_box
          {\hbox{\small\bfseries\tablename\c_space_tl\thetable\c_space_tl
                 \normalfont(continued)}\vskip3pt\box_use:N\l_mooj_header_box}
      }
  }
\cs_new_protected:Npn \mooj_measure_available:
  {
    \par\penalty0
    \dim_compare:nNnTF {\pagegoal} = {\maxdimen}
      {\dim_set:Nn \l_mooj_available_dim {\vsize}}
      {
        \dim_set:Nn \l_mooj_available_dim
          {\pagegoal-\pagetotal-\pagedepth}
      }
    \dim_sub:Nn \l_mooj_available_dim {0.5pt}
  }

\cs_new_protected:Npn \mooj_find_split:
  {
    \int_zero:N \l_mooj_lower_int
    \int_set:Nn \l_mooj_upper_int
      {\l_mooj_total_int-\l_mooj_first_int+1}
    \int_while_do:nn {\l_mooj_upper_int-\l_mooj_lower_int > 1}
      {
        \int_set:Nn \l_mooj_middle_int
          {\int_div_truncate:nn {\l_mooj_upper_int+\l_mooj_lower_int}{2}}
        \mooj_build_fragment:n {\l_mooj_first_int+\l_mooj_middle_int-1}
        \dim_compare:nNnTF
          {\l_mooj_fragment_dim} > {\l_mooj_available_dim}
          {\int_set_eq:NN \l_mooj_upper_int \l_mooj_middle_int}
          {\int_set_eq:NN \l_mooj_lower_int \l_mooj_middle_int}
      }
    \int_set:Nn \l_mooj_take_int
      {
        \int_min:nn {\l_mooj_lower_int}
          {\l_mooj_total_int-\l_mooj_first_int-1}
      }
    \int_compare:nNnTF {\l_mooj_take_int} < {2}
      {
        \dim_compare:nNnTF {\pagetotal} < {1pt}
          {
            \PackageError{moo-wyckoff}
              {A~Wyckoff~class~cannot~fit~within~the~page~height}
              {Check~the~available~height~and~the~landscape~page~margins.}
            \int_set:Nn \l_mooj_first_int {\l_mooj_total_int+1}
          }
          {\mooj_next_page:}
      }
      {
        \mooj_build_fragment:n {\l_mooj_first_int+\l_mooj_take_int-1}
        \mooj_place_fragment:
        \int_add:Nn \l_mooj_first_int {\l_mooj_take_int}
        \mooj_next_page:
      }
  }

\cs_new_protected:Npn \MOOJointClass #1#2#3#4
  {
    \tl_set:Nn \l_mooj_multiplicity_tl {#1}
    \tl_set:Nn \l_mooj_letter_tl {#2}
    \tl_set:Nn \l_mooj_group_tl {#3}
    \seq_clear:N \l_mooj_rows_seq
    #4
    \int_set:Nn \l_mooj_total_int {\seq_count:N \l_mooj_rows_seq}
    \int_set:Nn \l_mooj_first_int {1}
    \int_while_do:nn {\l_mooj_first_int <= \l_mooj_total_int}
      {
        \mooj_measure_available:
        \mooj_build_fragment:n {\l_mooj_total_int}
        \dim_compare:nNnTF
          {\l_mooj_fragment_dim} > {\l_mooj_available_dim}
          {\mooj_find_split:}
          {
            \mooj_place_fragment:
            \int_set:Nn \l_mooj_first_int {\l_mooj_total_int+1}
          }
      }
  }

\cs_new_protected:Npn \MOOJointEndTable
  {\par\addvspace{10pt}\penalty0}
\ExplSyntaxOff

\MOOJointTable{Wyckoff MOOs and tensorial forms for \mbox{\texttt{1.1.1.1.L}}}{tab:magnetic-orientation-001,tab:moo-responses-001}
\MOOJointClass{2}{a}{\(G_{a}=\bigl\{\)\(\{E\mathbin{\Vert} E\}\)\(\bigr\}\)}{
  \MOOJointRow{\{E\mathbin{\Vert} E\}}{(n_{x},n_{y},n_{z})}{A}{B}{(P_{3},P_{2},P_{1})}{(M_{3},M_{2},M_{1})}
  \MOOJointRow{\{C_{2\perp}\Theta\mathbin{\Vert} E\}}{(-n_{x},-n_{y},-n_{z})}{A}{-B}{(P_{3},P_{2},P_{1})}{(-M_{3},-M_{2},-M_{1})}
}
\MOOJointEndTable

\MOOJointTable{Wyckoff MOOs and tensorial forms for \mbox{\texttt{1.2.1.1.L}}}{tab:magnetic-orientation-002,tab:moo-responses-002}
\MOOJointClass{2}{a}{\(G_{a}=\bigl\{\)\(\{E\mathbin{\Vert} E\}\),\allowbreak{} \(\{\Theta\mathbin{\Vert} E\}\)\(\bigr\}\)}{
  \MOOJointRow{\{E\mathbin{\Vert} E\}}{(n_{x},n_{y},n_{z})}{A}{0}{(P_{3},P_{2},P_{1})}{(0,0,0)}
  \MOOJointRow{\{C_{2\perp}\Theta\mathbin{\Vert} E\}}{(-n_{x},-n_{y},-n_{z})}{A}{0}{(P_{3},P_{2},P_{1})}{(0,0,0)}
}
\MOOJointEndTable

\MOOJointTable{Wyckoff MOOs and tensorial forms for \mbox{\texttt{2.1.1.1.L}}}{tab:magnetic-orientation-003,tab:moo-responses-003}
\MOOJointClass{2}{a}{\(G_{a}=\bigl\{\)\(\{E\mathbin{\Vert} E\}\),\allowbreak{} \(\{E\mathbin{\Vert} I\}\)\(\bigr\}\)}{
  \MOOJointRow{\{E\mathbin{\Vert} E\}}{(n_{x},n_{y},n_{z})}{0}{0}{(0,0,0)}{(M_{3},M_{2},M_{1})}
  \MOOJointRow{\{C_{2\perp}\Theta\mathbin{\Vert} E\}}{(-n_{x},-n_{y},-n_{z})}{0}{0}{(0,0,0)}{(-M_{3},-M_{2},-M_{1})}
}
\MOOJointEndTable

\MOOJointTable{Wyckoff MOOs and tensorial forms for \mbox{\texttt{2.1.2.1.L}}}{tab:magnetic-orientation-004,tab:moo-responses-004}
\MOOJointClass{2}{a}{\(G_{a}=\bigl\{\)\(\{E\mathbin{\Vert} E\}\),\allowbreak{} \(\{\Theta\mathbin{\Vert} I\}\)\(\bigr\}\)}{
  \MOOJointRow{\{E\mathbin{\Vert} E\}}{(n_{x},n_{y},n_{z})}{0}{B}{(0,0,0)}{(0,0,0)}
  \MOOJointRow{\{C_{2\perp}\Theta\mathbin{\Vert} E\}}{(-n_{x},-n_{y},-n_{z})}{0}{-B}{(0,0,0)}{(0,0,0)}
}
\MOOJointEndTable

\MOOJointTable{Wyckoff MOOs and tensorial forms for \mbox{\texttt{2.2.1.1.L}}}{tab:magnetic-orientation-005,tab:moo-responses-005}
\MOOJointClass{2}{a}{\(G_{a}=\bigl\{\)\(\{E\mathbin{\Vert} E\}\),\allowbreak{} \(\{E\mathbin{\Vert} I\}\),\allowbreak{} \(\{\Theta\mathbin{\Vert} E\}\),\allowbreak{} \(\{\Theta\mathbin{\Vert} I\}\)\(\bigr\}\)}{
  \MOOJointRow{\{E\mathbin{\Vert} E\}}{(n_{x},n_{y},n_{z})}{0}{0}{(0,0,0)}{(0,0,0)}
  \MOOJointRow{\{C_{2\perp}\Theta\mathbin{\Vert} E\}}{(-n_{x},-n_{y},-n_{z})}{0}{0}{(0,0,0)}{(0,0,0)}
}
\MOOJointEndTable

\MOOJointTable{Wyckoff MOOs and tensorial forms for \mbox{\texttt{3.1.1.1.L}}, \mbox{\texttt{4.1.1.1.L}}, \mbox{\texttt{5.1.1.1.L}}}{tab:magnetic-orientation-006,tab:moo-responses-006}
\MOOJointClass{2}{a}{\(G_{a}=\bigl\{\)\(\{E\mathbin{\Vert} E\}\),\allowbreak{} \(\{E\mathbin{\Vert} C_{2y}\}\)\(\bigr\}\)}{
  \MOOJointRow{\{E\mathbin{\Vert} E\}}{(0,1,0)}{A}{B}{(0,P_{1},0)}{(0,M_{1},0)}
  \MOOJointRow{\{C_{2\perp}\Theta\mathbin{\Vert} E\}}{(0,-1,0)}{A}{-B}{(0,P_{1},0)}{(0,-M_{1},0)}
}
\MOOJointClass{2}{b}{\(G_{b}=\bigl\{\)\(\{E\mathbin{\Vert} E\}\),\allowbreak{} \(\{C_{2\perp}\Theta\mathbin{\Vert} C_{2y}\}\)\(\bigr\}\)}{
  \MOOJointRow{\{E\mathbin{\Vert} E\}}{(n_{x},0,n_{z})}{A}{0}{(0,P_{1},0)}{(M_{2},0,M_{1})}
  \MOOJointRow{\{E\mathbin{\Vert} C_{2y}\}}{(-n_{x},0,-n_{z})}{A}{0}{(0,P_{1},0)}{(-M_{2},0,-M_{1})}
}
\MOOJointClass{4}{c}{\(G_{c}=\bigl\{\)\(\{E\mathbin{\Vert} E\}\)\(\bigr\}\)}{
  \MOOJointRow{\{E\mathbin{\Vert} E\}}{(n_{x},n_{y},n_{z})}{A}{B}{(P_{3},P_{2},P_{1})}{(M_{3},M_{2},M_{1})}
  \MOOJointRow{\{E\mathbin{\Vert} C_{2y}\}}{(-n_{x},n_{y},-n_{z})}{A}{B}{(-P_{3},P_{2},-P_{1})}{(-M_{3},M_{2},-M_{1})}
  \MOOJointRow{\{C_{2\perp}\Theta\mathbin{\Vert} E\}}{(-n_{x},-n_{y},-n_{z})}{A}{-B}{(P_{3},P_{2},P_{1})}{(-M_{3},-M_{2},-M_{1})}
  \MOOJointRow{\{C_{2\perp}\Theta\mathbin{\Vert} C_{2y}\}}{(n_{x},-n_{y},n_{z})}{A}{-B}{(-P_{3},P_{2},-P_{1})}{(M_{3},-M_{2},M_{1})}
}
\MOOJointEndTable

\MOOJointTable{Wyckoff MOOs and tensorial forms for \mbox{\texttt{3.1.2.1.L}}, \mbox{\texttt{4.1.2.1.L}}, \mbox{\texttt{5.1.2.1.L}}}{tab:magnetic-orientation-007,tab:moo-responses-007}
\MOOJointClass{2}{a}{\(G_{a}=\bigl\{\)\(\{E\mathbin{\Vert} E\}\),\allowbreak{} \(\{\Theta\mathbin{\Vert} C_{2y}\}\)\(\bigr\}\)}{
  \MOOJointRow{\{E\mathbin{\Vert} E\}}{(0,1,0)}{A}{0}{(0,P_{1},0)}{(M_{2},0,M_{1})}
  \MOOJointRow{\{C_{2\perp}\Theta\mathbin{\Vert} E\}}{(0,-1,0)}{A}{0}{(0,P_{1},0)}{(-M_{2},0,-M_{1})}
}
\MOOJointClass{2}{b}{\(G_{b}=\bigl\{\)\(\{E\mathbin{\Vert} E\}\),\allowbreak{} \(\{C_{2\perp}\mathbin{\Vert} C_{2y}\}\)\(\bigr\}\)}{
  \MOOJointRow{\{E\mathbin{\Vert} E\}}{(n_{x},0,n_{z})}{A}{B}{(0,P_{1},0)}{(0,M_{1},0)}
  \MOOJointRow{\{\Theta\mathbin{\Vert} C_{2y}\}}{(-n_{x},0,-n_{z})}{A}{-B}{(0,P_{1},0)}{(0,-M_{1},0)}
}
\MOOJointClass{4}{c}{\(G_{c}=\bigl\{\)\(\{E\mathbin{\Vert} E\}\)\(\bigr\}\)}{
  \MOOJointRow{\{E\mathbin{\Vert} E\}}{(n_{x},n_{y},n_{z})}{A}{B}{(P_{3},P_{2},P_{1})}{(M_{3},M_{2},M_{1})}
  \MOOJointRow{\{\Theta\mathbin{\Vert} C_{2y}\}}{(-n_{x},n_{y},-n_{z})}{A}{-B}{(-P_{3},P_{2},-P_{1})}{(M_{3},-M_{2},M_{1})}
  \MOOJointRow{\{C_{2\perp}\Theta\mathbin{\Vert} E\}}{(-n_{x},-n_{y},-n_{z})}{A}{-B}{(P_{3},P_{2},P_{1})}{(-M_{3},-M_{2},-M_{1})}
  \MOOJointRow{\{C_{2\perp}\mathbin{\Vert} C_{2y}\}}{(n_{x},-n_{y},n_{z})}{A}{B}{(-P_{3},P_{2},-P_{1})}{(-M_{3},M_{2},-M_{1})}
}
\MOOJointEndTable

\MOOJointTable{Wyckoff MOOs and tensorial forms for \mbox{\texttt{3.2.1.1.L}}, \mbox{\texttt{3.2.1.2.L}}, \mbox{\texttt{3.2.1.3.L}}, \mbox{\texttt{3.2.1.4.L}}, \mbox{\texttt{4.2.1.1.L}}, \mbox{\texttt{5.2.1.1.L}}, \mbox{\texttt{5.2.1.2.L}}, \mbox{\texttt{5.2.1.3.L}}}{tab:magnetic-orientation-008,tab:moo-responses-008}
\MOOJointClass{2}{a}{\(G_{a}=\bigl\{\)\(\{E\mathbin{\Vert} E\}\),\allowbreak{} \(\{E\mathbin{\Vert} C_{2y}\}\),\allowbreak{} \(\{\Theta\mathbin{\Vert} E\}\),\allowbreak{} \(\{\Theta\mathbin{\Vert} C_{2y}\}\)\(\bigr\}\)}{
  \MOOJointRow{\{E\mathbin{\Vert} E\}}{(0,1,0)}{A}{0}{(0,P_{1},0)}{(0,0,0)}
  \MOOJointRow{\{C_{2\perp}\Theta\mathbin{\Vert} E\}}{(0,-1,0)}{A}{0}{(0,P_{1},0)}{(0,0,0)}
}
\MOOJointClass{2}{b}{\(G_{b}=\bigl\{\)\(\{E\mathbin{\Vert} E\}\),\allowbreak{} \(\{\Theta\mathbin{\Vert} E\}\),\allowbreak{} \(\{C_{2\perp}\Theta\mathbin{\Vert} C_{2y}\}\),\allowbreak{} \(\{C_{2\perp}\mathbin{\Vert} C_{2y}\}\)\(\bigr\}\)}{
  \MOOJointRow{\{E\mathbin{\Vert} E\}}{(n_{x},0,n_{z})}{A}{0}{(0,P_{1},0)}{(0,0,0)}
  \MOOJointRow{\{E\mathbin{\Vert} C_{2y}\}}{(-n_{x},0,-n_{z})}{A}{0}{(0,P_{1},0)}{(0,0,0)}
}
\MOOJointClass{4}{c}{\(G_{c}=\bigl\{\)\(\{E\mathbin{\Vert} E\}\),\allowbreak{} \(\{\Theta\mathbin{\Vert} E\}\)\(\bigr\}\)}{
  \MOOJointRow{\{E\mathbin{\Vert} E\}}{(n_{x},n_{y},n_{z})}{A}{0}{(P_{3},P_{2},P_{1})}{(0,0,0)}
  \MOOJointRow{\{E\mathbin{\Vert} C_{2y}\}}{(-n_{x},n_{y},-n_{z})}{A}{0}{(-P_{3},P_{2},-P_{1})}{(0,0,0)}
  \MOOJointRow{\{C_{2\perp}\Theta\mathbin{\Vert} E\}}{(-n_{x},-n_{y},-n_{z})}{A}{0}{(P_{3},P_{2},P_{1})}{(0,0,0)}
  \MOOJointRow{\{C_{2\perp}\Theta\mathbin{\Vert} C_{2y}\}}{(n_{x},-n_{y},n_{z})}{A}{0}{(-P_{3},P_{2},-P_{1})}{(0,0,0)}
}
\MOOJointEndTable

\MOOJointTable{Wyckoff MOOs and tensorial forms for \mbox{\texttt{6.1.1.1.L}}, \mbox{\texttt{7.1.1.1.L}}, \mbox{\texttt{8.1.1.1.L}}, \mbox{\texttt{9.1.1.1.L}}}{tab:magnetic-orientation-009,tab:moo-responses-009}
\MOOJointClass{2}{a}{\(G_{a}=\bigl\{\)\(\{E\mathbin{\Vert} E\}\),\allowbreak{} \(\{E\mathbin{\Vert} \sigma_{y}\}\)\(\bigr\}\)}{
  \MOOJointRow{\{E\mathbin{\Vert} E\}}{(0,1,0)}{0}{0}{(P_{2},0,P_{1})}{(0,M_{1},0)}
  \MOOJointRow{\{C_{2\perp}\Theta\mathbin{\Vert} E\}}{(0,-1,0)}{0}{0}{(P_{2},0,P_{1})}{(0,-M_{1},0)}
}
\MOOJointClass{2}{b}{\(G_{b}=\bigl\{\)\(\{E\mathbin{\Vert} E\}\),\allowbreak{} \(\{C_{2\perp}\Theta\mathbin{\Vert} \sigma_{y}\}\)\(\bigr\}\)}{
  \MOOJointRow{\{E\mathbin{\Vert} E\}}{(n_{x},0,n_{z})}{0}{B}{(P_{2},0,P_{1})}{(M_{2},0,M_{1})}
  \MOOJointRow{\{E\mathbin{\Vert} \sigma_{y}\}}{(-n_{x},0,-n_{z})}{0}{-B}{(P_{2},0,P_{1})}{(-M_{2},0,-M_{1})}
}
\MOOJointClass{4}{c}{\(G_{c}=\bigl\{\)\(\{E\mathbin{\Vert} E\}\)\(\bigr\}\)}{
  \MOOJointRow{\{E\mathbin{\Vert} E\}}{(n_{x},n_{y},n_{z})}{A}{B}{(P_{3},P_{2},P_{1})}{(M_{3},M_{2},M_{1})}
  \MOOJointRow{\{E\mathbin{\Vert} \sigma_{y}\}}{(-n_{x},n_{y},-n_{z})}{-A}{-B}{(P_{3},-P_{2},P_{1})}{(-M_{3},M_{2},-M_{1})}
  \MOOJointRow{\{C_{2\perp}\Theta\mathbin{\Vert} E\}}{(-n_{x},-n_{y},-n_{z})}{A}{-B}{(P_{3},P_{2},P_{1})}{(-M_{3},-M_{2},-M_{1})}
  \MOOJointRow{\{C_{2\perp}\Theta\mathbin{\Vert} \sigma_{y}\}}{(n_{x},-n_{y},n_{z})}{-A}{B}{(P_{3},-P_{2},P_{1})}{(M_{3},-M_{2},M_{1})}
}
\MOOJointEndTable

\MOOJointTable{Wyckoff MOOs and tensorial forms for \mbox{\texttt{6.1.2.1.L}}, \mbox{\texttt{7.1.2.1.L}}, \mbox{\texttt{8.1.2.1.L}}, \mbox{\texttt{9.1.2.1.L}}}{tab:magnetic-orientation-010,tab:moo-responses-010}
\MOOJointClass{2}{a}{\(G_{a}=\bigl\{\)\(\{E\mathbin{\Vert} E\}\),\allowbreak{} \(\{\Theta\mathbin{\Vert} \sigma_{y}\}\)\(\bigr\}\)}{
  \MOOJointRow{\{E\mathbin{\Vert} E\}}{(0,1,0)}{0}{B}{(P_{2},0,P_{1})}{(M_{2},0,M_{1})}
  \MOOJointRow{\{C_{2\perp}\Theta\mathbin{\Vert} E\}}{(0,-1,0)}{0}{-B}{(P_{2},0,P_{1})}{(-M_{2},0,-M_{1})}
}
\MOOJointClass{2}{b}{\(G_{b}=\bigl\{\)\(\{E\mathbin{\Vert} E\}\),\allowbreak{} \(\{C_{2\perp}\mathbin{\Vert} \sigma_{y}\}\)\(\bigr\}\)}{
  \MOOJointRow{\{E\mathbin{\Vert} E\}}{(n_{x},0,n_{z})}{0}{0}{(P_{2},0,P_{1})}{(0,M_{1},0)}
  \MOOJointRow{\{\Theta\mathbin{\Vert} \sigma_{y}\}}{(-n_{x},0,-n_{z})}{0}{0}{(P_{2},0,P_{1})}{(0,-M_{1},0)}
}
\MOOJointClass{4}{c}{\(G_{c}=\bigl\{\)\(\{E\mathbin{\Vert} E\}\)\(\bigr\}\)}{
  \MOOJointRow{\{E\mathbin{\Vert} E\}}{(n_{x},n_{y},n_{z})}{A}{B}{(P_{3},P_{2},P_{1})}{(M_{3},M_{2},M_{1})}
  \MOOJointRow{\{\Theta\mathbin{\Vert} \sigma_{y}\}}{(-n_{x},n_{y},-n_{z})}{-A}{B}{(P_{3},-P_{2},P_{1})}{(M_{3},-M_{2},M_{1})}
  \MOOJointRow{\{C_{2\perp}\Theta\mathbin{\Vert} E\}}{(-n_{x},-n_{y},-n_{z})}{A}{-B}{(P_{3},P_{2},P_{1})}{(-M_{3},-M_{2},-M_{1})}
  \MOOJointRow{\{C_{2\perp}\mathbin{\Vert} \sigma_{y}\}}{(n_{x},-n_{y},n_{z})}{-A}{-B}{(P_{3},-P_{2},P_{1})}{(-M_{3},M_{2},-M_{1})}
}
\MOOJointEndTable

\MOOJointTable{Wyckoff MOOs and tensorial forms for \mbox{\texttt{6.2.1.1.L}}, \mbox{\texttt{6.2.1.2.L}}, \mbox{\texttt{6.2.1.3.L}}, \mbox{\texttt{6.2.1.4.L}}, \mbox{\texttt{7.2.1.1.L}}, \mbox{\texttt{7.2.1.2.L}}, \mbox{\texttt{7.2.1.3.L}}, \mbox{\texttt{8.2.1.1.L}}, \mbox{\texttt{8.2.1.2.L}}, \mbox{\texttt{8.2.1.3.L}}, \mbox{\texttt{8.2.1.4.L}}, \mbox{\texttt{9.2.1.1.L}}}{tab:magnetic-orientation-011,tab:moo-responses-011}
\MOOJointClass{2}{a}{\(G_{a}=\bigl\{\)\(\{E\mathbin{\Vert} E\}\),\allowbreak{} \(\{E\mathbin{\Vert} \sigma_{y}\}\),\allowbreak{} \(\{\Theta\mathbin{\Vert} E\}\),\allowbreak{} \(\{\Theta\mathbin{\Vert} \sigma_{y}\}\)\(\bigr\}\)}{
  \MOOJointRow{\{E\mathbin{\Vert} E\}}{(0,1,0)}{0}{0}{(P_{2},0,P_{1})}{(0,0,0)}
  \MOOJointRow{\{C_{2\perp}\Theta\mathbin{\Vert} E\}}{(0,-1,0)}{0}{0}{(P_{2},0,P_{1})}{(0,0,0)}
}
\MOOJointClass{2}{b}{\(G_{b}=\bigl\{\)\(\{E\mathbin{\Vert} E\}\),\allowbreak{} \(\{\Theta\mathbin{\Vert} E\}\),\allowbreak{} \(\{C_{2\perp}\Theta\mathbin{\Vert} \sigma_{y}\}\),\allowbreak{} \(\{C_{2\perp}\mathbin{\Vert} \sigma_{y}\}\)\(\bigr\}\)}{
  \MOOJointRow{\{E\mathbin{\Vert} E\}}{(n_{x},0,n_{z})}{0}{0}{(P_{2},0,P_{1})}{(0,0,0)}
  \MOOJointRow{\{E\mathbin{\Vert} \sigma_{y}\}}{(-n_{x},0,-n_{z})}{0}{0}{(P_{2},0,P_{1})}{(0,0,0)}
}
\MOOJointClass{4}{c}{\(G_{c}=\bigl\{\)\(\{E\mathbin{\Vert} E\}\),\allowbreak{} \(\{\Theta\mathbin{\Vert} E\}\)\(\bigr\}\)}{
  \MOOJointRow{\{E\mathbin{\Vert} E\}}{(n_{x},n_{y},n_{z})}{A}{0}{(P_{3},P_{2},P_{1})}{(0,0,0)}
  \MOOJointRow{\{E\mathbin{\Vert} \sigma_{y}\}}{(-n_{x},n_{y},-n_{z})}{-A}{0}{(P_{3},-P_{2},P_{1})}{(0,0,0)}
  \MOOJointRow{\{C_{2\perp}\Theta\mathbin{\Vert} E\}}{(-n_{x},-n_{y},-n_{z})}{A}{0}{(P_{3},P_{2},P_{1})}{(0,0,0)}
  \MOOJointRow{\{C_{2\perp}\Theta\mathbin{\Vert} \sigma_{y}\}}{(n_{x},-n_{y},n_{z})}{-A}{0}{(P_{3},-P_{2},P_{1})}{(0,0,0)}
}
\MOOJointEndTable

\MOOJointTable{Wyckoff MOOs and tensorial forms for \mbox{\texttt{10.1.1.1.L}}, \mbox{\texttt{11.1.1.1.L}}, \mbox{\texttt{12.1.1.1.L}}, \mbox{\texttt{13.1.1.1.L}}, \mbox{\texttt{14.1.1.1.L}}, \mbox{\texttt{15.1.1.1.L}}}{tab:magnetic-orientation-012,tab:moo-responses-012}
\MOOJointClass{2}{a}{\(G_{a}=\bigl\{\)\(\{E\mathbin{\Vert} E\}\),\allowbreak{} \(\{E\mathbin{\Vert} C_{2y}\}\),\allowbreak{} \(\{E\mathbin{\Vert} I\}\),\allowbreak{} \(\{E\mathbin{\Vert} \sigma_{y}\}\)\(\bigr\}\)}{
  \MOOJointRow{\{E\mathbin{\Vert} E\}}{(0,1,0)}{0}{0}{(0,0,0)}{(0,M_{1},0)}
  \MOOJointRow{\{C_{2\perp}\Theta\mathbin{\Vert} E\}}{(0,-1,0)}{0}{0}{(0,0,0)}{(0,-M_{1},0)}
}
\MOOJointClass{2}{b}{\(G_{b}=\bigl\{\)\(\{E\mathbin{\Vert} E\}\),\allowbreak{} \(\{E\mathbin{\Vert} I\}\),\allowbreak{} \(\{C_{2\perp}\Theta\mathbin{\Vert} C_{2y}\}\),\allowbreak{} \(\{C_{2\perp}\Theta\mathbin{\Vert} \sigma_{y}\}\)\(\bigr\}\)}{
  \MOOJointRow{\{E\mathbin{\Vert} E\}}{(n_{x},0,n_{z})}{0}{0}{(0,0,0)}{(M_{2},0,M_{1})}
  \MOOJointRow{\{E\mathbin{\Vert} C_{2y}\}}{(-n_{x},0,-n_{z})}{0}{0}{(0,0,0)}{(-M_{2},0,-M_{1})}
}
\MOOJointClass{4}{c}{\(G_{c}=\bigl\{\)\(\{E\mathbin{\Vert} E\}\),\allowbreak{} \(\{E\mathbin{\Vert} I\}\)\(\bigr\}\)}{
  \MOOJointRow{\{E\mathbin{\Vert} E\}}{(n_{x},n_{y},n_{z})}{0}{0}{(0,0,0)}{(M_{3},M_{2},M_{1})}
  \MOOJointRow{\{E\mathbin{\Vert} C_{2y}\}}{(-n_{x},n_{y},-n_{z})}{0}{0}{(0,0,0)}{(-M_{3},M_{2},-M_{1})}
  \MOOJointRow{\{C_{2\perp}\Theta\mathbin{\Vert} E\}}{(-n_{x},-n_{y},-n_{z})}{0}{0}{(0,0,0)}{(-M_{3},-M_{2},-M_{1})}
  \MOOJointRow{\{C_{2\perp}\Theta\mathbin{\Vert} C_{2y}\}}{(n_{x},-n_{y},n_{z})}{0}{0}{(0,0,0)}{(M_{3},-M_{2},M_{1})}
}
\MOOJointEndTable

\MOOJointTable{Wyckoff MOOs and tensorial forms for \mbox{\texttt{10.1.2.1.L}}, \mbox{\texttt{11.1.2.1.L}}, \mbox{\texttt{12.1.2.1.L}}, \mbox{\texttt{13.1.2.1.L}}, \mbox{\texttt{14.1.2.1.L}}, \mbox{\texttt{15.1.2.1.L}}}{tab:magnetic-orientation-013,tab:moo-responses-013}
\MOOJointClass{2}{a}{\(G_{a}=\bigl\{\)\(\{E\mathbin{\Vert} E\}\),\allowbreak{} \(\{E\mathbin{\Vert} \sigma_{y}\}\),\allowbreak{} \(\{\Theta\mathbin{\Vert} C_{2y}\}\),\allowbreak{} \(\{\Theta\mathbin{\Vert} I\}\)\(\bigr\}\)}{
  \MOOJointRow{\{E\mathbin{\Vert} E\}}{(0,1,0)}{0}{0}{(0,0,0)}{(0,0,0)}
  \MOOJointRow{\{C_{2\perp}\Theta\mathbin{\Vert} E\}}{(0,-1,0)}{0}{0}{(0,0,0)}{(0,0,0)}
}
\MOOJointClass{2}{b}{\(G_{b}=\bigl\{\)\(\{E\mathbin{\Vert} E\}\),\allowbreak{} \(\{\Theta\mathbin{\Vert} I\}\),\allowbreak{} \(\{C_{2\perp}\Theta\mathbin{\Vert} \sigma_{y}\}\),\allowbreak{} \(\{C_{2\perp}\mathbin{\Vert} C_{2y}\}\)\(\bigr\}\)}{
  \MOOJointRow{\{E\mathbin{\Vert} E\}}{(n_{x},0,n_{z})}{0}{B}{(0,0,0)}{(0,0,0)}
  \MOOJointRow{\{E\mathbin{\Vert} \sigma_{y}\}}{(-n_{x},0,-n_{z})}{0}{-B}{(0,0,0)}{(0,0,0)}
}
\MOOJointClass{4}{c}{\(G_{c}=\bigl\{\)\(\{E\mathbin{\Vert} E\}\),\allowbreak{} \(\{\Theta\mathbin{\Vert} I\}\)\(\bigr\}\)}{
  \MOOJointRow{\{E\mathbin{\Vert} E\}}{(n_{x},n_{y},n_{z})}{0}{B}{(0,0,0)}{(0,0,0)}
  \MOOJointRow{\{E\mathbin{\Vert} \sigma_{y}\}}{(-n_{x},n_{y},-n_{z})}{0}{-B}{(0,0,0)}{(0,0,0)}
  \MOOJointRow{\{C_{2\perp}\Theta\mathbin{\Vert} E\}}{(-n_{x},-n_{y},-n_{z})}{0}{-B}{(0,0,0)}{(0,0,0)}
  \MOOJointRow{\{C_{2\perp}\Theta\mathbin{\Vert} \sigma_{y}\}}{(n_{x},-n_{y},n_{z})}{0}{B}{(0,0,0)}{(0,0,0)}
}
\MOOJointEndTable

\MOOJointTable{Wyckoff MOOs and tensorial forms for \mbox{\texttt{10.1.2.2.L}}, \mbox{\texttt{11.1.2.2.L}}, \mbox{\texttt{12.1.2.2.L}}, \mbox{\texttt{13.1.2.2.L}}, \mbox{\texttt{14.1.2.2.L}}, \mbox{\texttt{15.1.2.2.L}}}{tab:magnetic-orientation-014,tab:moo-responses-014}
\MOOJointClass{2}{a}{\(G_{a}=\bigl\{\)\(\{E\mathbin{\Vert} E\}\),\allowbreak{} \(\{E\mathbin{\Vert} C_{2y}\}\),\allowbreak{} \(\{\Theta\mathbin{\Vert} I\}\),\allowbreak{} \(\{\Theta\mathbin{\Vert} \sigma_{y}\}\)\(\bigr\}\)}{
  \MOOJointRow{\{E\mathbin{\Vert} E\}}{(0,1,0)}{0}{B}{(0,0,0)}{(0,0,0)}
  \MOOJointRow{\{C_{2\perp}\Theta\mathbin{\Vert} E\}}{(0,-1,0)}{0}{-B}{(0,0,0)}{(0,0,0)}
}
\MOOJointClass{2}{b}{\(G_{b}=\bigl\{\)\(\{E\mathbin{\Vert} E\}\),\allowbreak{} \(\{\Theta\mathbin{\Vert} I\}\),\allowbreak{} \(\{C_{2\perp}\Theta\mathbin{\Vert} C_{2y}\}\),\allowbreak{} \(\{C_{2\perp}\mathbin{\Vert} \sigma_{y}\}\)\(\bigr\}\)}{
  \MOOJointRow{\{E\mathbin{\Vert} E\}}{(n_{x},0,n_{z})}{0}{0}{(0,0,0)}{(0,0,0)}
  \MOOJointRow{\{E\mathbin{\Vert} C_{2y}\}}{(-n_{x},0,-n_{z})}{0}{0}{(0,0,0)}{(0,0,0)}
}
\MOOJointClass{4}{c}{\(G_{c}=\bigl\{\)\(\{E\mathbin{\Vert} E\}\),\allowbreak{} \(\{\Theta\mathbin{\Vert} I\}\)\(\bigr\}\)}{
  \MOOJointRow{\{E\mathbin{\Vert} E\}}{(n_{x},n_{y},n_{z})}{0}{B}{(0,0,0)}{(0,0,0)}
  \MOOJointRow{\{E\mathbin{\Vert} C_{2y}\}}{(-n_{x},n_{y},-n_{z})}{0}{B}{(0,0,0)}{(0,0,0)}
  \MOOJointRow{\{C_{2\perp}\Theta\mathbin{\Vert} E\}}{(-n_{x},-n_{y},-n_{z})}{0}{-B}{(0,0,0)}{(0,0,0)}
  \MOOJointRow{\{C_{2\perp}\Theta\mathbin{\Vert} C_{2y}\}}{(n_{x},-n_{y},n_{z})}{0}{-B}{(0,0,0)}{(0,0,0)}
}
\MOOJointEndTable

\MOOJointTable{Wyckoff MOOs and tensorial forms for \mbox{\texttt{10.1.2.3.L}}, \mbox{\texttt{11.1.2.3.L}}, \mbox{\texttt{12.1.2.3.L}}, \mbox{\texttt{13.1.2.3.L}}, \mbox{\texttt{14.1.2.3.L}}, \mbox{\texttt{15.1.2.3.L}}}{tab:magnetic-orientation-015,tab:moo-responses-015}
\MOOJointClass{2}{a}{\(G_{a}=\bigl\{\)\(\{E\mathbin{\Vert} E\}\),\allowbreak{} \(\{E\mathbin{\Vert} I\}\),\allowbreak{} \(\{\Theta\mathbin{\Vert} C_{2y}\}\),\allowbreak{} \(\{\Theta\mathbin{\Vert} \sigma_{y}\}\)\(\bigr\}\)}{
  \MOOJointRow{\{E\mathbin{\Vert} E\}}{(0,1,0)}{0}{0}{(0,0,0)}{(M_{2},0,M_{1})}
  \MOOJointRow{\{C_{2\perp}\Theta\mathbin{\Vert} E\}}{(0,-1,0)}{0}{0}{(0,0,0)}{(-M_{2},0,-M_{1})}
}
\MOOJointClass{2}{b}{\(G_{b}=\bigl\{\)\(\{E\mathbin{\Vert} E\}\),\allowbreak{} \(\{E\mathbin{\Vert} I\}\),\allowbreak{} \(\{C_{2\perp}\mathbin{\Vert} C_{2y}\}\),\allowbreak{} \(\{C_{2\perp}\mathbin{\Vert} \sigma_{y}\}\)\(\bigr\}\)}{
  \MOOJointRow{\{E\mathbin{\Vert} E\}}{(n_{x},0,n_{z})}{0}{0}{(0,0,0)}{(0,M_{1},0)}
  \MOOJointRow{\{\Theta\mathbin{\Vert} C_{2y}\}}{(-n_{x},0,-n_{z})}{0}{0}{(0,0,0)}{(0,-M_{1},0)}
}
\MOOJointClass{4}{c}{\(G_{c}=\bigl\{\)\(\{E\mathbin{\Vert} E\}\),\allowbreak{} \(\{E\mathbin{\Vert} I\}\)\(\bigr\}\)}{
  \MOOJointRow{\{E\mathbin{\Vert} E\}}{(n_{x},n_{y},n_{z})}{0}{0}{(0,0,0)}{(M_{3},M_{2},M_{1})}
  \MOOJointRow{\{\Theta\mathbin{\Vert} C_{2y}\}}{(-n_{x},n_{y},-n_{z})}{0}{0}{(0,0,0)}{(M_{3},-M_{2},M_{1})}
  \MOOJointRow{\{C_{2\perp}\Theta\mathbin{\Vert} E\}}{(-n_{x},-n_{y},-n_{z})}{0}{0}{(0,0,0)}{(-M_{3},-M_{2},-M_{1})}
  \MOOJointRow{\{C_{2\perp}\mathbin{\Vert} C_{2y}\}}{(n_{x},-n_{y},n_{z})}{0}{0}{(0,0,0)}{(-M_{3},M_{2},-M_{1})}
}
\MOOJointEndTable

\MOOJointTable{Wyckoff MOOs and tensorial forms for \mbox{\texttt{10.2.1.1.L}}, \mbox{\texttt{10.2.1.2.L}}, \mbox{\texttt{10.2.1.3.L}}, \mbox{\texttt{10.2.1.4.L}}, \mbox{\texttt{10.2.1.5.L}}, \mbox{\texttt{11.2.1.1.L}}, \mbox{\texttt{11.2.1.2.L}}, \mbox{\texttt{12.2.1.1.L}}, \mbox{\texttt{12.2.1.2.L}}, \mbox{\texttt{12.2.1.3.L}}, \mbox{\texttt{12.2.1.4.L}}, \mbox{\texttt{12.2.1.5.L}}, \mbox{\texttt{12.2.1.6.L}}, \mbox{\texttt{13.2.1.1.L}}, \mbox{\texttt{13.2.1.2.L}}, \mbox{\texttt{13.2.1.3.L}}, \mbox{\texttt{13.2.1.4.L}}, \mbox{\texttt{14.2.1.1.L}}, \mbox{\texttt{15.2.1.1.L}}, \mbox{\texttt{15.2.1.2.L}}}{tab:magnetic-orientation-016,tab:moo-responses-016}
\MOOJointClass{2}{a}{\(G_{a}=\bigl\{\)\(\{E\mathbin{\Vert} E\}\),\allowbreak{} \(\{E\mathbin{\Vert} C_{2y}\}\),\allowbreak{} \(\{E\mathbin{\Vert} I\}\),\allowbreak{} \(\{E\mathbin{\Vert} \sigma_{y}\}\),\allowbreak{} \(\{\Theta\mathbin{\Vert} E\}\),\allowbreak{} \(\{\Theta\mathbin{\Vert} C_{2y}\}\),\allowbreak{} \(\{\Theta\mathbin{\Vert} I\}\),\allowbreak{} \(\{\Theta\mathbin{\Vert} \sigma_{y}\}\)\(\bigr\}\)}{
  \MOOJointRow{\{E\mathbin{\Vert} E\}}{(0,1,0)}{0}{0}{(0,0,0)}{(0,0,0)}
  \MOOJointRow{\{C_{2\perp}\Theta\mathbin{\Vert} E\}}{(0,-1,0)}{0}{0}{(0,0,0)}{(0,0,0)}
}
\MOOJointClass{2}{b}{\(G_{b}=\bigl\{\)\(\{E\mathbin{\Vert} E\}\),\allowbreak{} \(\{E\mathbin{\Vert} I\}\),\allowbreak{} \(\{\Theta\mathbin{\Vert} E\}\),\allowbreak{} \(\{\Theta\mathbin{\Vert} I\}\),\allowbreak{} \(\{C_{2\perp}\Theta\mathbin{\Vert} C_{2y}\}\),\allowbreak{} \(\{C_{2\perp}\Theta\mathbin{\Vert} \sigma_{y}\}\),\allowbreak{} \(\{C_{2\perp}\mathbin{\Vert} C_{2y}\}\),\allowbreak{} \(\{C_{2\perp}\mathbin{\Vert} \sigma_{y}\}\)\(\bigr\}\)}{
  \MOOJointRow{\{E\mathbin{\Vert} E\}}{(n_{x},0,n_{z})}{0}{0}{(0,0,0)}{(0,0,0)}
  \MOOJointRow{\{E\mathbin{\Vert} C_{2y}\}}{(-n_{x},0,-n_{z})}{0}{0}{(0,0,0)}{(0,0,0)}
}
\MOOJointClass{4}{c}{\(G_{c}=\bigl\{\)\(\{E\mathbin{\Vert} E\}\),\allowbreak{} \(\{E\mathbin{\Vert} I\}\),\allowbreak{} \(\{\Theta\mathbin{\Vert} E\}\),\allowbreak{} \(\{\Theta\mathbin{\Vert} I\}\)\(\bigr\}\)}{
  \MOOJointRow{\{E\mathbin{\Vert} E\}}{(n_{x},n_{y},n_{z})}{0}{0}{(0,0,0)}{(0,0,0)}
  \MOOJointRow{\{E\mathbin{\Vert} C_{2y}\}}{(-n_{x},n_{y},-n_{z})}{0}{0}{(0,0,0)}{(0,0,0)}
  \MOOJointRow{\{C_{2\perp}\Theta\mathbin{\Vert} E\}}{(-n_{x},-n_{y},-n_{z})}{0}{0}{(0,0,0)}{(0,0,0)}
  \MOOJointRow{\{C_{2\perp}\Theta\mathbin{\Vert} C_{2y}\}}{(n_{x},-n_{y},n_{z})}{0}{0}{(0,0,0)}{(0,0,0)}
}
\MOOJointEndTable

\MOOJointTable{Wyckoff MOOs and tensorial forms for \mbox{\texttt{16.1.1.1.L}}, \mbox{\texttt{17.1.1.1.L}}, \mbox{\texttt{18.1.1.1.L}}, \mbox{\texttt{19.1.1.1.L}}, \mbox{\texttt{20.1.1.1.L}}, \mbox{\texttt{21.1.1.1.L}}, \mbox{\texttt{22.1.1.1.L}}, \mbox{\texttt{23.1.1.1.L}}, \mbox{\texttt{24.1.1.1.L}}}{tab:magnetic-orientation-017,tab:moo-responses-017}
\MOOJointClass{2}{a}{\(G_{a}=\bigl\{\)\(\{E\mathbin{\Vert} E\}\),\allowbreak{} \(\{E\mathbin{\Vert} C_{2x}\}\),\allowbreak{} \(\{C_{2\perp}\Theta\mathbin{\Vert} C_{2z}\}\),\allowbreak{} \(\{C_{2\perp}\Theta\mathbin{\Vert} C_{2y}\}\)\(\bigr\}\)}{
  \MOOJointRow{\{E\mathbin{\Vert} E\}}{(1,0,0)}{A}{0}{(0,0,0)}{(M_{1},0,0)}
  \MOOJointRow{\{E\mathbin{\Vert} C_{2z}\}}{(-1,0,0)}{A}{0}{(0,0,0)}{(-M_{1},0,0)}
}
\MOOJointClass{2}{b}{\(G_{b}=\bigl\{\)\(\{E\mathbin{\Vert} E\}\),\allowbreak{} \(\{E\mathbin{\Vert} C_{2z}\}\),\allowbreak{} \(\{C_{2\perp}\Theta\mathbin{\Vert} C_{2y}\}\),\allowbreak{} \(\{C_{2\perp}\Theta\mathbin{\Vert} C_{2x}\}\)\(\bigr\}\)}{
  \MOOJointRow{\{E\mathbin{\Vert} E\}}{(0,0,1)}{A}{0}{(0,0,0)}{(0,0,M_{1})}
  \MOOJointRow{\{E\mathbin{\Vert} C_{2y}\}}{(0,0,-1)}{A}{0}{(0,0,0)}{(0,0,-M_{1})}
}
\MOOJointClass{2}{c}{\(G_{c}=\bigl\{\)\(\{E\mathbin{\Vert} E\}\),\allowbreak{} \(\{E\mathbin{\Vert} C_{2y}\}\),\allowbreak{} \(\{C_{2\perp}\Theta\mathbin{\Vert} C_{2z}\}\),\allowbreak{} \(\{C_{2\perp}\Theta\mathbin{\Vert} C_{2x}\}\)\(\bigr\}\)}{
  \MOOJointRow{\{E\mathbin{\Vert} E\}}{(0,1,0)}{A}{0}{(0,0,0)}{(0,M_{1},0)}
  \MOOJointRow{\{E\mathbin{\Vert} C_{2z}\}}{(0,-1,0)}{A}{0}{(0,0,0)}{(0,-M_{1},0)}
}
\MOOJointClass{4}{d}{\(G_{d}=\bigl\{\)\(\{E\mathbin{\Vert} E\}\),\allowbreak{} \(\{C_{2\perp}\Theta\mathbin{\Vert} C_{2x}\}\)\(\bigr\}\)}{
  \MOOJointRow{\{E\mathbin{\Vert} E\}}{(0,n_{y},n_{z})}{A}{0}{(P_{1},0,0)}{(0,M_{2},M_{1})}
  \MOOJointRow{\{E\mathbin{\Vert} C_{2z}\}}{(0,-n_{y},n_{z})}{A}{0}{(-P_{1},0,0)}{(0,-M_{2},M_{1})}
  \MOOJointRow{\{E\mathbin{\Vert} C_{2y}\}}{(0,n_{y},-n_{z})}{A}{0}{(-P_{1},0,0)}{(0,M_{2},-M_{1})}
  \MOOJointRow{\{E\mathbin{\Vert} C_{2x}\}}{(0,-n_{y},-n_{z})}{A}{0}{(P_{1},0,0)}{(0,-M_{2},-M_{1})}
}
\MOOJointClass{4}{e}{\(G_{e}=\bigl\{\)\(\{E\mathbin{\Vert} E\}\),\allowbreak{} \(\{C_{2\perp}\Theta\mathbin{\Vert} C_{2z}\}\)\(\bigr\}\)}{
  \MOOJointRow{\{E\mathbin{\Vert} E\}}{(n_{x},n_{y},0)}{A}{0}{(0,0,P_{1})}{(M_{2},M_{1},0)}
  \MOOJointRow{\{E\mathbin{\Vert} C_{2z}\}}{(-n_{x},-n_{y},0)}{A}{0}{(0,0,P_{1})}{(-M_{2},-M_{1},0)}
  \MOOJointRow{\{E\mathbin{\Vert} C_{2y}\}}{(-n_{x},n_{y},0)}{A}{0}{(0,0,-P_{1})}{(-M_{2},M_{1},0)}
  \MOOJointRow{\{E\mathbin{\Vert} C_{2x}\}}{(n_{x},-n_{y},0)}{A}{0}{(0,0,-P_{1})}{(M_{2},-M_{1},0)}
}
\MOOJointClass{4}{f}{\(G_{f}=\bigl\{\)\(\{E\mathbin{\Vert} E\}\),\allowbreak{} \(\{C_{2\perp}\Theta\mathbin{\Vert} C_{2y}\}\)\(\bigr\}\)}{
  \MOOJointRow{\{E\mathbin{\Vert} E\}}{(n_{x},0,n_{z})}{A}{0}{(0,P_{1},0)}{(M_{2},0,M_{1})}
  \MOOJointRow{\{E\mathbin{\Vert} C_{2z}\}}{(-n_{x},0,n_{z})}{A}{0}{(0,-P_{1},0)}{(-M_{2},0,M_{1})}
  \MOOJointRow{\{E\mathbin{\Vert} C_{2y}\}}{(-n_{x},0,-n_{z})}{A}{0}{(0,P_{1},0)}{(-M_{2},0,-M_{1})}
  \MOOJointRow{\{E\mathbin{\Vert} C_{2x}\}}{(n_{x},0,-n_{z})}{A}{0}{(0,-P_{1},0)}{(M_{2},0,-M_{1})}
}
\MOOJointClass{8}{g}{\(G_{g}=\bigl\{\)\(\{E\mathbin{\Vert} E\}\)\(\bigr\}\)}{
  \MOOJointRow{\{E\mathbin{\Vert} E\}}{(n_{x},n_{y},n_{z})}{A}{B}{(P_{3},P_{2},P_{1})}{(M_{3},M_{2},M_{1})}
  \MOOJointRow{\{E\mathbin{\Vert} C_{2z}\}}{(-n_{x},-n_{y},n_{z})}{A}{B}{(-P_{3},-P_{2},P_{1})}{(-M_{3},-M_{2},M_{1})}
  \MOOJointRow{\{E\mathbin{\Vert} C_{2y}\}}{(-n_{x},n_{y},-n_{z})}{A}{B}{(-P_{3},P_{2},-P_{1})}{(-M_{3},M_{2},-M_{1})}
  \MOOJointRow{\{E\mathbin{\Vert} C_{2x}\}}{(n_{x},-n_{y},-n_{z})}{A}{B}{(P_{3},-P_{2},-P_{1})}{(M_{3},-M_{2},-M_{1})}
  \MOOJointRow{\{C_{2\perp}\Theta\mathbin{\Vert} E\}}{(-n_{x},-n_{y},-n_{z})}{A}{-B}{(P_{3},P_{2},P_{1})}{(-M_{3},-M_{2},-M_{1})}
  \MOOJointRow{\{C_{2\perp}\Theta\mathbin{\Vert} C_{2z}\}}{(n_{x},n_{y},-n_{z})}{A}{-B}{(-P_{3},-P_{2},P_{1})}{(M_{3},M_{2},-M_{1})}
  \MOOJointRow{\{C_{2\perp}\Theta\mathbin{\Vert} C_{2y}\}}{(n_{x},-n_{y},n_{z})}{A}{-B}{(-P_{3},P_{2},-P_{1})}{(M_{3},-M_{2},M_{1})}
  \MOOJointRow{\{C_{2\perp}\Theta\mathbin{\Vert} C_{2x}\}}{(-n_{x},n_{y},n_{z})}{A}{-B}{(P_{3},-P_{2},-P_{1})}{(-M_{3},M_{2},M_{1})}
}
\MOOJointEndTable

\MOOJointTable{Wyckoff MOOs and tensorial forms for \mbox{\texttt{16.1.2.1.L}}, \mbox{\texttt{17.1.2.1.L}}, \mbox{\texttt{18.1.2.2.L}}, \mbox{\texttt{20.1.2.2.L}}, \mbox{\texttt{21.1.2.2.L}}, \mbox{\texttt{22.1.2.1.L}}}{tab:magnetic-orientation-018,tab:moo-responses-018}
\MOOJointClass{2}{a}{\(G_{a}=\bigl\{\)\(\{E\mathbin{\Vert} E\}\),\allowbreak{} \(\{\Theta\mathbin{\Vert} C_{2x}\}\),\allowbreak{} \(\{C_{2\perp}\Theta\mathbin{\Vert} C_{2z}\}\),\allowbreak{} \(\{C_{2\perp}\mathbin{\Vert} C_{2y}\}\)\(\bigr\}\)}{
  \MOOJointRow{\{E\mathbin{\Vert} E\}}{(1,0,0)}{A}{0}{(0,0,0)}{(0,M_{1},0)}
  \MOOJointRow{\{E\mathbin{\Vert} C_{2z}\}}{(-1,0,0)}{A}{0}{(0,0,0)}{(0,-M_{1},0)}
}
\MOOJointClass{2}{b}{\(G_{b}=\bigl\{\)\(\{E\mathbin{\Vert} E\}\),\allowbreak{} \(\{E\mathbin{\Vert} C_{2z}\}\),\allowbreak{} \(\{C_{2\perp}\mathbin{\Vert} C_{2y}\}\),\allowbreak{} \(\{C_{2\perp}\mathbin{\Vert} C_{2x}\}\)\(\bigr\}\)}{
  \MOOJointRow{\{E\mathbin{\Vert} E\}}{(0,0,1)}{A}{B}{(0,0,0)}{(0,0,0)}
  \MOOJointRow{\{\Theta\mathbin{\Vert} C_{2y}\}}{(0,0,-1)}{A}{-B}{(0,0,0)}{(0,0,0)}
}
\MOOJointClass{2}{c}{\(G_{c}=\bigl\{\)\(\{E\mathbin{\Vert} E\}\),\allowbreak{} \(\{\Theta\mathbin{\Vert} C_{2y}\}\),\allowbreak{} \(\{C_{2\perp}\Theta\mathbin{\Vert} C_{2z}\}\),\allowbreak{} \(\{C_{2\perp}\mathbin{\Vert} C_{2x}\}\)\(\bigr\}\)}{
  \MOOJointRow{\{E\mathbin{\Vert} E\}}{(0,1,0)}{A}{0}{(0,0,0)}{(M_{1},0,0)}
  \MOOJointRow{\{E\mathbin{\Vert} C_{2z}\}}{(0,-1,0)}{A}{0}{(0,0,0)}{(-M_{1},0,0)}
}
\MOOJointClass{4}{d}{\(G_{d}=\bigl\{\)\(\{E\mathbin{\Vert} E\}\),\allowbreak{} \(\{C_{2\perp}\mathbin{\Vert} C_{2x}\}\)\(\bigr\}\)}{
  \MOOJointRow{\{E\mathbin{\Vert} E\}}{(0,n_{y},n_{z})}{A}{B}{(P_{1},0,0)}{(M_{1},0,0)}
  \MOOJointRow{\{E\mathbin{\Vert} C_{2z}\}}{(0,-n_{y},n_{z})}{A}{B}{(-P_{1},0,0)}{(-M_{1},0,0)}
  \MOOJointRow{\{\Theta\mathbin{\Vert} C_{2y}\}}{(0,n_{y},-n_{z})}{A}{-B}{(-P_{1},0,0)}{(M_{1},0,0)}
  \MOOJointRow{\{\Theta\mathbin{\Vert} C_{2x}\}}{(0,-n_{y},-n_{z})}{A}{-B}{(P_{1},0,0)}{(-M_{1},0,0)}
}
\MOOJointClass{4}{e}{\(G_{e}=\bigl\{\)\(\{E\mathbin{\Vert} E\}\),\allowbreak{} \(\{C_{2\perp}\Theta\mathbin{\Vert} C_{2z}\}\)\(\bigr\}\)}{
  \MOOJointRow{\{E\mathbin{\Vert} E\}}{(n_{x},n_{y},0)}{A}{0}{(0,0,P_{1})}{(M_{2},M_{1},0)}
  \MOOJointRow{\{E\mathbin{\Vert} C_{2z}\}}{(-n_{x},-n_{y},0)}{A}{0}{(0,0,P_{1})}{(-M_{2},-M_{1},0)}
  \MOOJointRow{\{\Theta\mathbin{\Vert} C_{2y}\}}{(-n_{x},n_{y},0)}{A}{0}{(0,0,-P_{1})}{(M_{2},-M_{1},0)}
  \MOOJointRow{\{\Theta\mathbin{\Vert} C_{2x}\}}{(n_{x},-n_{y},0)}{A}{0}{(0,0,-P_{1})}{(-M_{2},M_{1},0)}
}
\MOOJointClass{4}{f}{\(G_{f}=\bigl\{\)\(\{E\mathbin{\Vert} E\}\),\allowbreak{} \(\{C_{2\perp}\mathbin{\Vert} C_{2y}\}\)\(\bigr\}\)}{
  \MOOJointRow{\{E\mathbin{\Vert} E\}}{(n_{x},0,n_{z})}{A}{B}{(0,P_{1},0)}{(0,M_{1},0)}
  \MOOJointRow{\{E\mathbin{\Vert} C_{2z}\}}{(-n_{x},0,n_{z})}{A}{B}{(0,-P_{1},0)}{(0,-M_{1},0)}
  \MOOJointRow{\{\Theta\mathbin{\Vert} C_{2y}\}}{(-n_{x},0,-n_{z})}{A}{-B}{(0,P_{1},0)}{(0,-M_{1},0)}
  \MOOJointRow{\{\Theta\mathbin{\Vert} C_{2x}\}}{(n_{x},0,-n_{z})}{A}{-B}{(0,-P_{1},0)}{(0,M_{1},0)}
}
\MOOJointClass{8}{g}{\(G_{g}=\bigl\{\)\(\{E\mathbin{\Vert} E\}\)\(\bigr\}\)}{
  \MOOJointRow{\{E\mathbin{\Vert} E\}}{(n_{x},n_{y},n_{z})}{A}{B}{(P_{3},P_{2},P_{1})}{(M_{3},M_{2},M_{1})}
  \MOOJointRow{\{E\mathbin{\Vert} C_{2z}\}}{(-n_{x},-n_{y},n_{z})}{A}{B}{(-P_{3},-P_{2},P_{1})}{(-M_{3},-M_{2},M_{1})}
  \MOOJointRow{\{\Theta\mathbin{\Vert} C_{2y}\}}{(-n_{x},n_{y},-n_{z})}{A}{-B}{(-P_{3},P_{2},-P_{1})}{(M_{3},-M_{2},M_{1})}
  \MOOJointRow{\{\Theta\mathbin{\Vert} C_{2x}\}}{(n_{x},-n_{y},-n_{z})}{A}{-B}{(P_{3},-P_{2},-P_{1})}{(-M_{3},M_{2},M_{1})}
  \MOOJointRow{\{C_{2\perp}\Theta\mathbin{\Vert} E\}}{(-n_{x},-n_{y},-n_{z})}{A}{-B}{(P_{3},P_{2},P_{1})}{(-M_{3},-M_{2},-M_{1})}
  \MOOJointRow{\{C_{2\perp}\Theta\mathbin{\Vert} C_{2z}\}}{(n_{x},n_{y},-n_{z})}{A}{-B}{(-P_{3},-P_{2},P_{1})}{(M_{3},M_{2},-M_{1})}
  \MOOJointRow{\{C_{2\perp}\mathbin{\Vert} C_{2y}\}}{(n_{x},-n_{y},n_{z})}{A}{B}{(-P_{3},P_{2},-P_{1})}{(-M_{3},M_{2},-M_{1})}
  \MOOJointRow{\{C_{2\perp}\mathbin{\Vert} C_{2x}\}}{(-n_{x},n_{y},n_{z})}{A}{B}{(P_{3},-P_{2},-P_{1})}{(M_{3},-M_{2},-M_{1})}
}
\MOOJointEndTable

\MOOJointTable{Wyckoff MOOs and tensorial forms for \mbox{\texttt{16.2.1.1.L}}, \mbox{\texttt{16.2.1.2.L}}, \mbox{\texttt{16.2.1.3.L}}, \mbox{\texttt{16.2.1.4.L}}, \mbox{\texttt{17.2.1.1.L}}, \mbox{\texttt{17.2.1.2.L}}, \mbox{\texttt{17.2.1.3.L}}, \mbox{\texttt{18.2.1.1.L}}, \mbox{\texttt{18.2.1.2.L}}, \mbox{\texttt{20.2.1.1.L}}, \mbox{\texttt{20.2.1.2.L}}, \mbox{\texttt{20.2.1.3.L}}, \mbox{\texttt{21.2.1.1.L}}, \mbox{\texttt{21.2.1.2.L}}, \mbox{\texttt{21.2.1.3.L}}, \mbox{\texttt{21.2.1.4.L}}, \mbox{\texttt{21.2.1.5.L}}, \mbox{\texttt{21.2.1.6.L}}, \mbox{\texttt{21.2.1.7.L}}, \mbox{\texttt{22.2.1.1.L}}, \mbox{\texttt{22.2.1.2.L}}, \mbox{\texttt{23.2.1.1.L}}, \mbox{\texttt{23.2.1.2.L}}, \mbox{\texttt{24.2.1.1.L}}, \mbox{\texttt{24.2.1.2.L}}}{tab:magnetic-orientation-019,tab:moo-responses-019}
\MOOJointClass{2}{a}{\(G_{a}=\bigl\{\)\(\{E\mathbin{\Vert} E\}\),\allowbreak{} \(\{E\mathbin{\Vert} C_{2x}\}\),\allowbreak{} \(\{\Theta\mathbin{\Vert} E\}\),\allowbreak{} \(\{\Theta\mathbin{\Vert} C_{2x}\}\),\allowbreak{} \(\{C_{2\perp}\Theta\mathbin{\Vert} C_{2z}\}\),\allowbreak{} \(\{C_{2\perp}\Theta\mathbin{\Vert} C_{2y}\}\),\allowbreak{} \(\{C_{2\perp}\mathbin{\Vert} C_{2z}\}\),\allowbreak{} \(\{C_{2\perp}\mathbin{\Vert} C_{2y}\}\)\(\bigr\}\)}{
  \MOOJointRow{\{E\mathbin{\Vert} E\}}{(1,0,0)}{A}{0}{(0,0,0)}{(0,0,0)}
  \MOOJointRow{\{E\mathbin{\Vert} C_{2z}\}}{(-1,0,0)}{A}{0}{(0,0,0)}{(0,0,0)}
}
\MOOJointClass{2}{b}{\(G_{b}=\bigl\{\)\(\{E\mathbin{\Vert} E\}\),\allowbreak{} \(\{E\mathbin{\Vert} C_{2z}\}\),\allowbreak{} \(\{\Theta\mathbin{\Vert} E\}\),\allowbreak{} \(\{\Theta\mathbin{\Vert} C_{2z}\}\),\allowbreak{} \(\{C_{2\perp}\Theta\mathbin{\Vert} C_{2y}\}\),\allowbreak{} \(\{C_{2\perp}\Theta\mathbin{\Vert} C_{2x}\}\),\allowbreak{} \(\{C_{2\perp}\mathbin{\Vert} C_{2y}\}\),\allowbreak{} \(\{C_{2\perp}\mathbin{\Vert} C_{2x}\}\)\(\bigr\}\)}{
  \MOOJointRow{\{E\mathbin{\Vert} E\}}{(0,0,1)}{A}{0}{(0,0,0)}{(0,0,0)}
  \MOOJointRow{\{E\mathbin{\Vert} C_{2y}\}}{(0,0,-1)}{A}{0}{(0,0,0)}{(0,0,0)}
}
\MOOJointClass{2}{c}{\(G_{c}=\bigl\{\)\(\{E\mathbin{\Vert} E\}\),\allowbreak{} \(\{E\mathbin{\Vert} C_{2y}\}\),\allowbreak{} \(\{\Theta\mathbin{\Vert} E\}\),\allowbreak{} \(\{\Theta\mathbin{\Vert} C_{2y}\}\),\allowbreak{} \(\{C_{2\perp}\Theta\mathbin{\Vert} C_{2z}\}\),\allowbreak{} \(\{C_{2\perp}\Theta\mathbin{\Vert} C_{2x}\}\),\allowbreak{} \(\{C_{2\perp}\mathbin{\Vert} C_{2z}\}\),\allowbreak{} \(\{C_{2\perp}\mathbin{\Vert} C_{2x}\}\)\(\bigr\}\)}{
  \MOOJointRow{\{E\mathbin{\Vert} E\}}{(0,1,0)}{A}{0}{(0,0,0)}{(0,0,0)}
  \MOOJointRow{\{E\mathbin{\Vert} C_{2z}\}}{(0,-1,0)}{A}{0}{(0,0,0)}{(0,0,0)}
}
\MOOJointClass{4}{d}{\(G_{d}=\bigl\{\)\(\{E\mathbin{\Vert} E\}\),\allowbreak{} \(\{\Theta\mathbin{\Vert} E\}\),\allowbreak{} \(\{C_{2\perp}\Theta\mathbin{\Vert} C_{2x}\}\),\allowbreak{} \(\{C_{2\perp}\mathbin{\Vert} C_{2x}\}\)\(\bigr\}\)}{
  \MOOJointRow{\{E\mathbin{\Vert} E\}}{(0,n_{y},n_{z})}{A}{0}{(P_{1},0,0)}{(0,0,0)}
  \MOOJointRow{\{E\mathbin{\Vert} C_{2z}\}}{(0,-n_{y},n_{z})}{A}{0}{(-P_{1},0,0)}{(0,0,0)}
  \MOOJointRow{\{E\mathbin{\Vert} C_{2y}\}}{(0,n_{y},-n_{z})}{A}{0}{(-P_{1},0,0)}{(0,0,0)}
  \MOOJointRow{\{E\mathbin{\Vert} C_{2x}\}}{(0,-n_{y},-n_{z})}{A}{0}{(P_{1},0,0)}{(0,0,0)}
}
\MOOJointClass{4}{e}{\(G_{e}=\bigl\{\)\(\{E\mathbin{\Vert} E\}\),\allowbreak{} \(\{\Theta\mathbin{\Vert} E\}\),\allowbreak{} \(\{C_{2\perp}\Theta\mathbin{\Vert} C_{2z}\}\),\allowbreak{} \(\{C_{2\perp}\mathbin{\Vert} C_{2z}\}\)\(\bigr\}\)}{
  \MOOJointRow{\{E\mathbin{\Vert} E\}}{(n_{x},n_{y},0)}{A}{0}{(0,0,P_{1})}{(0,0,0)}
  \MOOJointRow{\{E\mathbin{\Vert} C_{2z}\}}{(-n_{x},-n_{y},0)}{A}{0}{(0,0,P_{1})}{(0,0,0)}
  \MOOJointRow{\{E\mathbin{\Vert} C_{2y}\}}{(-n_{x},n_{y},0)}{A}{0}{(0,0,-P_{1})}{(0,0,0)}
  \MOOJointRow{\{E\mathbin{\Vert} C_{2x}\}}{(n_{x},-n_{y},0)}{A}{0}{(0,0,-P_{1})}{(0,0,0)}
}
\MOOJointClass{4}{f}{\(G_{f}=\bigl\{\)\(\{E\mathbin{\Vert} E\}\),\allowbreak{} \(\{\Theta\mathbin{\Vert} E\}\),\allowbreak{} \(\{C_{2\perp}\Theta\mathbin{\Vert} C_{2y}\}\),\allowbreak{} \(\{C_{2\perp}\mathbin{\Vert} C_{2y}\}\)\(\bigr\}\)}{
  \MOOJointRow{\{E\mathbin{\Vert} E\}}{(n_{x},0,n_{z})}{A}{0}{(0,P_{1},0)}{(0,0,0)}
  \MOOJointRow{\{E\mathbin{\Vert} C_{2z}\}}{(-n_{x},0,n_{z})}{A}{0}{(0,-P_{1},0)}{(0,0,0)}
  \MOOJointRow{\{E\mathbin{\Vert} C_{2y}\}}{(-n_{x},0,-n_{z})}{A}{0}{(0,P_{1},0)}{(0,0,0)}
  \MOOJointRow{\{E\mathbin{\Vert} C_{2x}\}}{(n_{x},0,-n_{z})}{A}{0}{(0,-P_{1},0)}{(0,0,0)}
}
\MOOJointClass{8}{g}{\(G_{g}=\bigl\{\)\(\{E\mathbin{\Vert} E\}\),\allowbreak{} \(\{\Theta\mathbin{\Vert} E\}\)\(\bigr\}\)}{
  \MOOJointRow{\{E\mathbin{\Vert} E\}}{(n_{x},n_{y},n_{z})}{A}{0}{(P_{3},P_{2},P_{1})}{(0,0,0)}
  \MOOJointRow{\{E\mathbin{\Vert} C_{2z}\}}{(-n_{x},-n_{y},n_{z})}{A}{0}{(-P_{3},-P_{2},P_{1})}{(0,0,0)}
  \MOOJointRow{\{E\mathbin{\Vert} C_{2y}\}}{(-n_{x},n_{y},-n_{z})}{A}{0}{(-P_{3},P_{2},-P_{1})}{(0,0,0)}
  \MOOJointRow{\{E\mathbin{\Vert} C_{2x}\}}{(n_{x},-n_{y},-n_{z})}{A}{0}{(P_{3},-P_{2},-P_{1})}{(0,0,0)}
  \MOOJointRow{\{C_{2\perp}\Theta\mathbin{\Vert} E\}}{(-n_{x},-n_{y},-n_{z})}{A}{0}{(P_{3},P_{2},P_{1})}{(0,0,0)}
  \MOOJointRow{\{C_{2\perp}\Theta\mathbin{\Vert} C_{2z}\}}{(n_{x},n_{y},-n_{z})}{A}{0}{(-P_{3},-P_{2},P_{1})}{(0,0,0)}
  \MOOJointRow{\{C_{2\perp}\Theta\mathbin{\Vert} C_{2y}\}}{(n_{x},-n_{y},n_{z})}{A}{0}{(-P_{3},P_{2},-P_{1})}{(0,0,0)}
  \MOOJointRow{\{C_{2\perp}\Theta\mathbin{\Vert} C_{2x}\}}{(-n_{x},n_{y},n_{z})}{A}{0}{(P_{3},-P_{2},-P_{1})}{(0,0,0)}
}
\MOOJointEndTable

\MOOJointTable{Wyckoff MOOs and tensorial forms for \mbox{\texttt{17.1.2.2.L}}, \mbox{\texttt{18.1.2.1.L}}, \mbox{\texttt{21.1.2.1.L}}, \mbox{\texttt{24.1.2.1.L}}}{tab:magnetic-orientation-020,tab:moo-responses-020}
\MOOJointClass{2}{a}{\(G_{a}=\bigl\{\)\(\{E\mathbin{\Vert} E\}\),\allowbreak{} \(\{\Theta\mathbin{\Vert} C_{2y}\}\),\allowbreak{} \(\{C_{2\perp}\Theta\mathbin{\Vert} C_{2x}\}\),\allowbreak{} \(\{C_{2\perp}\mathbin{\Vert} C_{2z}\}\)\(\bigr\}\)}{
  \MOOJointRow{\{E\mathbin{\Vert} E\}}{(0,1,0)}{A}{0}{(0,0,0)}{(0,0,M_{1})}
  \MOOJointRow{\{E\mathbin{\Vert} C_{2x}\}}{(0,-1,0)}{A}{0}{(0,0,0)}{(0,0,-M_{1})}
}
\MOOJointClass{2}{b}{\(G_{b}=\bigl\{\)\(\{E\mathbin{\Vert} E\}\),\allowbreak{} \(\{E\mathbin{\Vert} C_{2x}\}\),\allowbreak{} \(\{C_{2\perp}\mathbin{\Vert} C_{2z}\}\),\allowbreak{} \(\{C_{2\perp}\mathbin{\Vert} C_{2y}\}\)\(\bigr\}\)}{
  \MOOJointRow{\{E\mathbin{\Vert} E\}}{(1,0,0)}{A}{B}{(0,0,0)}{(0,0,0)}
  \MOOJointRow{\{\Theta\mathbin{\Vert} C_{2z}\}}{(-1,0,0)}{A}{-B}{(0,0,0)}{(0,0,0)}
}
\MOOJointClass{2}{c}{\(G_{c}=\bigl\{\)\(\{E\mathbin{\Vert} E\}\),\allowbreak{} \(\{\Theta\mathbin{\Vert} C_{2z}\}\),\allowbreak{} \(\{C_{2\perp}\Theta\mathbin{\Vert} C_{2x}\}\),\allowbreak{} \(\{C_{2\perp}\mathbin{\Vert} C_{2y}\}\)\(\bigr\}\)}{
  \MOOJointRow{\{E\mathbin{\Vert} E\}}{(0,0,1)}{A}{0}{(0,0,0)}{(0,M_{1},0)}
  \MOOJointRow{\{E\mathbin{\Vert} C_{2x}\}}{(0,0,-1)}{A}{0}{(0,0,0)}{(0,-M_{1},0)}
}
\MOOJointClass{4}{d}{\(G_{d}=\bigl\{\)\(\{E\mathbin{\Vert} E\}\),\allowbreak{} \(\{C_{2\perp}\mathbin{\Vert} C_{2y}\}\)\(\bigr\}\)}{
  \MOOJointRow{\{E\mathbin{\Vert} E\}}{(n_{x},0,n_{z})}{A}{B}{(0,P_{1},0)}{(0,M_{1},0)}
  \MOOJointRow{\{E\mathbin{\Vert} C_{2x}\}}{(n_{x},0,-n_{z})}{A}{B}{(0,-P_{1},0)}{(0,-M_{1},0)}
  \MOOJointRow{\{\Theta\mathbin{\Vert} C_{2z}\}}{(-n_{x},0,n_{z})}{A}{-B}{(0,-P_{1},0)}{(0,M_{1},0)}
  \MOOJointRow{\{\Theta\mathbin{\Vert} C_{2y}\}}{(-n_{x},0,-n_{z})}{A}{-B}{(0,P_{1},0)}{(0,-M_{1},0)}
}
\MOOJointClass{4}{e}{\(G_{e}=\bigl\{\)\(\{E\mathbin{\Vert} E\}\),\allowbreak{} \(\{C_{2\perp}\Theta\mathbin{\Vert} C_{2x}\}\)\(\bigr\}\)}{
  \MOOJointRow{\{E\mathbin{\Vert} E\}}{(0,n_{y},n_{z})}{A}{0}{(P_{1},0,0)}{(0,M_{2},M_{1})}
  \MOOJointRow{\{E\mathbin{\Vert} C_{2x}\}}{(0,-n_{y},-n_{z})}{A}{0}{(P_{1},0,0)}{(0,-M_{2},-M_{1})}
  \MOOJointRow{\{\Theta\mathbin{\Vert} C_{2z}\}}{(0,-n_{y},n_{z})}{A}{0}{(-P_{1},0,0)}{(0,M_{2},-M_{1})}
  \MOOJointRow{\{\Theta\mathbin{\Vert} C_{2y}\}}{(0,n_{y},-n_{z})}{A}{0}{(-P_{1},0,0)}{(0,-M_{2},M_{1})}
}
\MOOJointClass{4}{f}{\(G_{f}=\bigl\{\)\(\{E\mathbin{\Vert} E\}\),\allowbreak{} \(\{C_{2\perp}\mathbin{\Vert} C_{2z}\}\)\(\bigr\}\)}{
  \MOOJointRow{\{E\mathbin{\Vert} E\}}{(n_{x},n_{y},0)}{A}{B}{(0,0,P_{1})}{(0,0,M_{1})}
  \MOOJointRow{\{E\mathbin{\Vert} C_{2x}\}}{(n_{x},-n_{y},0)}{A}{B}{(0,0,-P_{1})}{(0,0,-M_{1})}
  \MOOJointRow{\{\Theta\mathbin{\Vert} C_{2z}\}}{(-n_{x},-n_{y},0)}{A}{-B}{(0,0,P_{1})}{(0,0,-M_{1})}
  \MOOJointRow{\{\Theta\mathbin{\Vert} C_{2y}\}}{(-n_{x},n_{y},0)}{A}{-B}{(0,0,-P_{1})}{(0,0,M_{1})}
}
\MOOJointClass{8}{g}{\(G_{g}=\bigl\{\)\(\{E\mathbin{\Vert} E\}\)\(\bigr\}\)}{
  \MOOJointRow{\{E\mathbin{\Vert} E\}}{(n_{x},n_{y},n_{z})}{A}{B}{(P_{3},P_{2},P_{1})}{(M_{3},M_{2},M_{1})}
  \MOOJointRow{\{E\mathbin{\Vert} C_{2x}\}}{(n_{x},-n_{y},-n_{z})}{A}{B}{(P_{3},-P_{2},-P_{1})}{(M_{3},-M_{2},-M_{1})}
  \MOOJointRow{\{\Theta\mathbin{\Vert} C_{2z}\}}{(-n_{x},-n_{y},n_{z})}{A}{-B}{(-P_{3},-P_{2},P_{1})}{(M_{3},M_{2},-M_{1})}
  \MOOJointRow{\{\Theta\mathbin{\Vert} C_{2y}\}}{(-n_{x},n_{y},-n_{z})}{A}{-B}{(-P_{3},P_{2},-P_{1})}{(M_{3},-M_{2},M_{1})}
  \MOOJointRow{\{C_{2\perp}\Theta\mathbin{\Vert} E\}}{(-n_{x},-n_{y},-n_{z})}{A}{-B}{(P_{3},P_{2},P_{1})}{(-M_{3},-M_{2},-M_{1})}
  \MOOJointRow{\{C_{2\perp}\Theta\mathbin{\Vert} C_{2x}\}}{(-n_{x},n_{y},n_{z})}{A}{-B}{(P_{3},-P_{2},-P_{1})}{(-M_{3},M_{2},M_{1})}
  \MOOJointRow{\{C_{2\perp}\mathbin{\Vert} C_{2z}\}}{(n_{x},n_{y},-n_{z})}{A}{B}{(-P_{3},-P_{2},P_{1})}{(-M_{3},-M_{2},M_{1})}
  \MOOJointRow{\{C_{2\perp}\mathbin{\Vert} C_{2y}\}}{(n_{x},-n_{y},n_{z})}{A}{B}{(-P_{3},P_{2},-P_{1})}{(-M_{3},M_{2},-M_{1})}
}
\MOOJointEndTable

\MOOJointTable{Wyckoff MOOs and tensorial forms for \mbox{\texttt{19.1.2.1.L}}, \mbox{\texttt{20.1.2.1.L}}, \mbox{\texttt{23.1.2.1.L}}}{tab:magnetic-orientation-021,tab:moo-responses-021}
\MOOJointClass{2}{a}{\(G_{a}=\bigl\{\)\(\{E\mathbin{\Vert} E\}\),\allowbreak{} \(\{\Theta\mathbin{\Vert} C_{2x}\}\),\allowbreak{} \(\{C_{2\perp}\Theta\mathbin{\Vert} C_{2y}\}\),\allowbreak{} \(\{C_{2\perp}\mathbin{\Vert} C_{2z}\}\)\(\bigr\}\)}{
  \MOOJointRow{\{E\mathbin{\Vert} E\}}{(1,0,0)}{A}{0}{(0,0,0)}{(0,0,M_{1})}
  \MOOJointRow{\{E\mathbin{\Vert} C_{2y}\}}{(-1,0,0)}{A}{0}{(0,0,0)}{(0,0,-M_{1})}
}
\MOOJointClass{2}{b}{\(G_{b}=\bigl\{\)\(\{E\mathbin{\Vert} E\}\),\allowbreak{} \(\{E\mathbin{\Vert} C_{2y}\}\),\allowbreak{} \(\{C_{2\perp}\mathbin{\Vert} C_{2z}\}\),\allowbreak{} \(\{C_{2\perp}\mathbin{\Vert} C_{2x}\}\)\(\bigr\}\)}{
  \MOOJointRow{\{E\mathbin{\Vert} E\}}{(0,1,0)}{A}{B}{(0,0,0)}{(0,0,0)}
  \MOOJointRow{\{\Theta\mathbin{\Vert} C_{2z}\}}{(0,-1,0)}{A}{-B}{(0,0,0)}{(0,0,0)}
}
\MOOJointClass{2}{c}{\(G_{c}=\bigl\{\)\(\{E\mathbin{\Vert} E\}\),\allowbreak{} \(\{\Theta\mathbin{\Vert} C_{2z}\}\),\allowbreak{} \(\{C_{2\perp}\Theta\mathbin{\Vert} C_{2y}\}\),\allowbreak{} \(\{C_{2\perp}\mathbin{\Vert} C_{2x}\}\)\(\bigr\}\)}{
  \MOOJointRow{\{E\mathbin{\Vert} E\}}{(0,0,1)}{A}{0}{(0,0,0)}{(M_{1},0,0)}
  \MOOJointRow{\{E\mathbin{\Vert} C_{2y}\}}{(0,0,-1)}{A}{0}{(0,0,0)}{(-M_{1},0,0)}
}
\MOOJointClass{4}{d}{\(G_{d}=\bigl\{\)\(\{E\mathbin{\Vert} E\}\),\allowbreak{} \(\{C_{2\perp}\mathbin{\Vert} C_{2x}\}\)\(\bigr\}\)}{
  \MOOJointRow{\{E\mathbin{\Vert} E\}}{(0,n_{y},n_{z})}{A}{B}{(P_{1},0,0)}{(M_{1},0,0)}
  \MOOJointRow{\{E\mathbin{\Vert} C_{2y}\}}{(0,n_{y},-n_{z})}{A}{B}{(-P_{1},0,0)}{(-M_{1},0,0)}
  \MOOJointRow{\{\Theta\mathbin{\Vert} C_{2z}\}}{(0,-n_{y},n_{z})}{A}{-B}{(-P_{1},0,0)}{(M_{1},0,0)}
  \MOOJointRow{\{\Theta\mathbin{\Vert} C_{2x}\}}{(0,-n_{y},-n_{z})}{A}{-B}{(P_{1},0,0)}{(-M_{1},0,0)}
}
\MOOJointClass{4}{e}{\(G_{e}=\bigl\{\)\(\{E\mathbin{\Vert} E\}\),\allowbreak{} \(\{C_{2\perp}\Theta\mathbin{\Vert} C_{2y}\}\)\(\bigr\}\)}{
  \MOOJointRow{\{E\mathbin{\Vert} E\}}{(n_{x},0,n_{z})}{A}{0}{(0,P_{1},0)}{(M_{2},0,M_{1})}
  \MOOJointRow{\{E\mathbin{\Vert} C_{2y}\}}{(-n_{x},0,-n_{z})}{A}{0}{(0,P_{1},0)}{(-M_{2},0,-M_{1})}
  \MOOJointRow{\{\Theta\mathbin{\Vert} C_{2z}\}}{(-n_{x},0,n_{z})}{A}{0}{(0,-P_{1},0)}{(M_{2},0,-M_{1})}
  \MOOJointRow{\{\Theta\mathbin{\Vert} C_{2x}\}}{(n_{x},0,-n_{z})}{A}{0}{(0,-P_{1},0)}{(-M_{2},0,M_{1})}
}
\MOOJointClass{4}{f}{\(G_{f}=\bigl\{\)\(\{E\mathbin{\Vert} E\}\),\allowbreak{} \(\{C_{2\perp}\mathbin{\Vert} C_{2z}\}\)\(\bigr\}\)}{
  \MOOJointRow{\{E\mathbin{\Vert} E\}}{(n_{x},n_{y},0)}{A}{B}{(0,0,P_{1})}{(0,0,M_{1})}
  \MOOJointRow{\{E\mathbin{\Vert} C_{2y}\}}{(-n_{x},n_{y},0)}{A}{B}{(0,0,-P_{1})}{(0,0,-M_{1})}
  \MOOJointRow{\{\Theta\mathbin{\Vert} C_{2z}\}}{(-n_{x},-n_{y},0)}{A}{-B}{(0,0,P_{1})}{(0,0,-M_{1})}
  \MOOJointRow{\{\Theta\mathbin{\Vert} C_{2x}\}}{(n_{x},-n_{y},0)}{A}{-B}{(0,0,-P_{1})}{(0,0,M_{1})}
}
\MOOJointClass{8}{g}{\(G_{g}=\bigl\{\)\(\{E\mathbin{\Vert} E\}\)\(\bigr\}\)}{
  \MOOJointRow{\{E\mathbin{\Vert} E\}}{(n_{x},n_{y},n_{z})}{A}{B}{(P_{3},P_{2},P_{1})}{(M_{3},M_{2},M_{1})}
  \MOOJointRow{\{E\mathbin{\Vert} C_{2y}\}}{(-n_{x},n_{y},-n_{z})}{A}{B}{(-P_{3},P_{2},-P_{1})}{(-M_{3},M_{2},-M_{1})}
  \MOOJointRow{\{\Theta\mathbin{\Vert} C_{2z}\}}{(-n_{x},-n_{y},n_{z})}{A}{-B}{(-P_{3},-P_{2},P_{1})}{(M_{3},M_{2},-M_{1})}
  \MOOJointRow{\{\Theta\mathbin{\Vert} C_{2x}\}}{(n_{x},-n_{y},-n_{z})}{A}{-B}{(P_{3},-P_{2},-P_{1})}{(-M_{3},M_{2},M_{1})}
  \MOOJointRow{\{C_{2\perp}\Theta\mathbin{\Vert} E\}}{(-n_{x},-n_{y},-n_{z})}{A}{-B}{(P_{3},P_{2},P_{1})}{(-M_{3},-M_{2},-M_{1})}
  \MOOJointRow{\{C_{2\perp}\Theta\mathbin{\Vert} C_{2y}\}}{(n_{x},-n_{y},n_{z})}{A}{-B}{(-P_{3},P_{2},-P_{1})}{(M_{3},-M_{2},M_{1})}
  \MOOJointRow{\{C_{2\perp}\mathbin{\Vert} C_{2z}\}}{(n_{x},n_{y},-n_{z})}{A}{B}{(-P_{3},-P_{2},P_{1})}{(-M_{3},-M_{2},M_{1})}
  \MOOJointRow{\{C_{2\perp}\mathbin{\Vert} C_{2x}\}}{(-n_{x},n_{y},n_{z})}{A}{B}{(P_{3},-P_{2},-P_{1})}{(M_{3},-M_{2},-M_{1})}
}
\MOOJointEndTable

\MOOJointTable{Wyckoff MOOs and tensorial forms for \mbox{\texttt{25.1.1.1.L}}, \mbox{\texttt{26.1.1.1.L}}, \mbox{\texttt{27.1.1.1.L}}, \mbox{\texttt{28.1.1.1.L}}, \mbox{\texttt{29.1.1.1.L}}, \mbox{\texttt{30.1.1.1.L}}, \mbox{\texttt{31.1.1.1.L}}, \mbox{\texttt{32.1.1.1.L}}, \mbox{\texttt{33.1.1.1.L}}, \mbox{\texttt{34.1.1.1.L}}, \mbox{\texttt{35.1.1.1.L}}, \mbox{\texttt{36.1.1.1.L}}, \mbox{\texttt{37.1.1.1.L}}, \mbox{\texttt{38.1.1.1.L}}, \mbox{\texttt{39.1.1.1.L}}, \mbox{\texttt{40.1.1.1.L}}, \mbox{\texttt{41.1.1.1.L}}, \mbox{\texttt{42.1.1.1.L}}, \mbox{\texttt{43.1.1.1.L}}, \mbox{\texttt{44.1.1.1.L}}, \mbox{\texttt{45.1.1.1.L}}, \mbox{\texttt{46.1.1.1.L}}}{tab:magnetic-orientation-022,tab:moo-responses-022}
\MOOJointClass{2}{a}{\(G_{a}=\bigl\{\)\(\{E\mathbin{\Vert} E\}\),\allowbreak{} \(\{E\mathbin{\Vert} C_{2z}\}\),\allowbreak{} \(\{C_{2\perp}\Theta\mathbin{\Vert} \sigma_{y}\}\),\allowbreak{} \(\{C_{2\perp}\Theta\mathbin{\Vert} \sigma_{x}\}\)\(\bigr\}\)}{
  \MOOJointRow{\{E\mathbin{\Vert} E\}}{(0,0,1)}{0}{B}{(0,0,P_{1})}{(0,0,M_{1})}
  \MOOJointRow{\{E\mathbin{\Vert} \sigma_{y}\}}{(0,0,-1)}{0}{-B}{(0,0,P_{1})}{(0,0,-M_{1})}
}
\MOOJointClass{2}{b}{\(G_{b}=\bigl\{\)\(\{E\mathbin{\Vert} E\}\),\allowbreak{} \(\{E\mathbin{\Vert} \sigma_{x}\}\),\allowbreak{} \(\{C_{2\perp}\Theta\mathbin{\Vert} C_{2z}\}\),\allowbreak{} \(\{C_{2\perp}\Theta\mathbin{\Vert} \sigma_{y}\}\)\(\bigr\}\)}{
  \MOOJointRow{\{E\mathbin{\Vert} E\}}{(1,0,0)}{0}{0}{(0,0,P_{1})}{(M_{1},0,0)}
  \MOOJointRow{\{E\mathbin{\Vert} C_{2z}\}}{(-1,0,0)}{0}{0}{(0,0,P_{1})}{(-M_{1},0,0)}
}
\MOOJointClass{2}{c}{\(G_{c}=\bigl\{\)\(\{E\mathbin{\Vert} E\}\),\allowbreak{} \(\{E\mathbin{\Vert} \sigma_{y}\}\),\allowbreak{} \(\{C_{2\perp}\Theta\mathbin{\Vert} C_{2z}\}\),\allowbreak{} \(\{C_{2\perp}\Theta\mathbin{\Vert} \sigma_{x}\}\)\(\bigr\}\)}{
  \MOOJointRow{\{E\mathbin{\Vert} E\}}{(0,1,0)}{0}{0}{(0,0,P_{1})}{(0,M_{1},0)}
  \MOOJointRow{\{E\mathbin{\Vert} C_{2z}\}}{(0,-1,0)}{0}{0}{(0,0,P_{1})}{(0,-M_{1},0)}
}
\MOOJointClass{4}{d}{\(G_{d}=\bigl\{\)\(\{E\mathbin{\Vert} E\}\),\allowbreak{} \(\{C_{2\perp}\Theta\mathbin{\Vert} C_{2z}\}\)\(\bigr\}\)}{
  \MOOJointRow{\{E\mathbin{\Vert} E\}}{(n_{x},n_{y},0)}{A}{0}{(0,0,P_{1})}{(M_{2},M_{1},0)}
  \MOOJointRow{\{E\mathbin{\Vert} C_{2z}\}}{(-n_{x},-n_{y},0)}{A}{0}{(0,0,P_{1})}{(-M_{2},-M_{1},0)}
  \MOOJointRow{\{E\mathbin{\Vert} \sigma_{y}\}}{(-n_{x},n_{y},0)}{-A}{0}{(0,0,P_{1})}{(-M_{2},M_{1},0)}
  \MOOJointRow{\{E\mathbin{\Vert} \sigma_{x}\}}{(n_{x},-n_{y},0)}{-A}{0}{(0,0,P_{1})}{(M_{2},-M_{1},0)}
}
\MOOJointClass{4}{e}{\(G_{e}=\bigl\{\)\(\{E\mathbin{\Vert} E\}\),\allowbreak{} \(\{C_{2\perp}\Theta\mathbin{\Vert} \sigma_{x}\}\)\(\bigr\}\)}{
  \MOOJointRow{\{E\mathbin{\Vert} E\}}{(0,n_{y},n_{z})}{0}{B}{(0,P_{2},P_{1})}{(0,M_{2},M_{1})}
  \MOOJointRow{\{E\mathbin{\Vert} C_{2z}\}}{(0,-n_{y},n_{z})}{0}{B}{(0,-P_{2},P_{1})}{(0,-M_{2},M_{1})}
  \MOOJointRow{\{E\mathbin{\Vert} \sigma_{y}\}}{(0,n_{y},-n_{z})}{0}{-B}{(0,-P_{2},P_{1})}{(0,M_{2},-M_{1})}
  \MOOJointRow{\{E\mathbin{\Vert} \sigma_{x}\}}{(0,-n_{y},-n_{z})}{0}{-B}{(0,P_{2},P_{1})}{(0,-M_{2},-M_{1})}
}
\MOOJointClass{4}{f}{\(G_{f}=\bigl\{\)\(\{E\mathbin{\Vert} E\}\),\allowbreak{} \(\{C_{2\perp}\Theta\mathbin{\Vert} \sigma_{y}\}\)\(\bigr\}\)}{
  \MOOJointRow{\{E\mathbin{\Vert} E\}}{(n_{x},0,n_{z})}{0}{B}{(P_{2},0,P_{1})}{(M_{2},0,M_{1})}
  \MOOJointRow{\{E\mathbin{\Vert} C_{2z}\}}{(-n_{x},0,n_{z})}{0}{B}{(-P_{2},0,P_{1})}{(-M_{2},0,M_{1})}
  \MOOJointRow{\{E\mathbin{\Vert} \sigma_{y}\}}{(-n_{x},0,-n_{z})}{0}{-B}{(P_{2},0,P_{1})}{(-M_{2},0,-M_{1})}
  \MOOJointRow{\{E\mathbin{\Vert} \sigma_{x}\}}{(n_{x},0,-n_{z})}{0}{-B}{(-P_{2},0,P_{1})}{(M_{2},0,-M_{1})}
}
\MOOJointClass{8}{g}{\(G_{g}=\bigl\{\)\(\{E\mathbin{\Vert} E\}\)\(\bigr\}\)}{
  \MOOJointRow{\{E\mathbin{\Vert} E\}}{(n_{x},n_{y},n_{z})}{A}{B}{(P_{3},P_{2},P_{1})}{(M_{3},M_{2},M_{1})}
  \MOOJointRow{\{E\mathbin{\Vert} C_{2z}\}}{(-n_{x},-n_{y},n_{z})}{A}{B}{(-P_{3},-P_{2},P_{1})}{(-M_{3},-M_{2},M_{1})}
  \MOOJointRow{\{E\mathbin{\Vert} \sigma_{y}\}}{(-n_{x},n_{y},-n_{z})}{-A}{-B}{(P_{3},-P_{2},P_{1})}{(-M_{3},M_{2},-M_{1})}
  \MOOJointRow{\{E\mathbin{\Vert} \sigma_{x}\}}{(n_{x},-n_{y},-n_{z})}{-A}{-B}{(-P_{3},P_{2},P_{1})}{(M_{3},-M_{2},-M_{1})}
  \MOOJointRow{\{C_{2\perp}\Theta\mathbin{\Vert} E\}}{(-n_{x},-n_{y},-n_{z})}{A}{-B}{(P_{3},P_{2},P_{1})}{(-M_{3},-M_{2},-M_{1})}
  \MOOJointRow{\{C_{2\perp}\Theta\mathbin{\Vert} C_{2z}\}}{(n_{x},n_{y},-n_{z})}{A}{-B}{(-P_{3},-P_{2},P_{1})}{(M_{3},M_{2},-M_{1})}
  \MOOJointRow{\{C_{2\perp}\Theta\mathbin{\Vert} \sigma_{y}\}}{(n_{x},-n_{y},n_{z})}{-A}{B}{(P_{3},-P_{2},P_{1})}{(M_{3},-M_{2},M_{1})}
  \MOOJointRow{\{C_{2\perp}\Theta\mathbin{\Vert} \sigma_{x}\}}{(-n_{x},n_{y},n_{z})}{-A}{B}{(-P_{3},P_{2},P_{1})}{(-M_{3},M_{2},M_{1})}
}
\MOOJointEndTable

\MOOJointTable{Wyckoff MOOs and tensorial forms for \mbox{\texttt{25.1.2.1.L}}, \mbox{\texttt{26.1.2.2.L}}, \mbox{\texttt{28.1.2.2.L}}, \mbox{\texttt{29.1.2.1.L}}, \mbox{\texttt{30.1.2.1.L}}, \mbox{\texttt{31.1.2.2.L}}, \mbox{\texttt{32.1.2.1.L}}, \mbox{\texttt{33.1.2.1.L}}, \mbox{\texttt{34.1.2.1.L}}, \mbox{\texttt{36.1.2.2.L}}, \mbox{\texttt{37.1.2.1.L}}, \mbox{\texttt{38.1.2.2.L}}, \mbox{\texttt{39.1.2.2.L}}, \mbox{\texttt{40.1.2.2.L}}, \mbox{\texttt{41.1.2.2.L}}, \mbox{\texttt{45.1.2.1.L}}, \mbox{\texttt{46.1.2.2.L}}}{tab:magnetic-orientation-023,tab:moo-responses-023}
\MOOJointClass{2}{a}{\(G_{a}=\bigl\{\)\(\{E\mathbin{\Vert} E\}\),\allowbreak{} \(\{\Theta\mathbin{\Vert} C_{2z}\}\),\allowbreak{} \(\{C_{2\perp}\Theta\mathbin{\Vert} \sigma_{x}\}\),\allowbreak{} \(\{C_{2\perp}\mathbin{\Vert} \sigma_{y}\}\)\(\bigr\}\)}{
  \MOOJointRow{\{E\mathbin{\Vert} E\}}{(0,0,1)}{0}{0}{(0,0,P_{1})}{(0,M_{1},0)}
  \MOOJointRow{\{E\mathbin{\Vert} \sigma_{x}\}}{(0,0,-1)}{0}{0}{(0,0,P_{1})}{(0,-M_{1},0)}
}
\MOOJointClass{2}{b}{\(G_{b}=\bigl\{\)\(\{E\mathbin{\Vert} E\}\),\allowbreak{} \(\{\Theta\mathbin{\Vert} \sigma_{y}\}\),\allowbreak{} \(\{C_{2\perp}\Theta\mathbin{\Vert} \sigma_{x}\}\),\allowbreak{} \(\{C_{2\perp}\mathbin{\Vert} C_{2z}\}\)\(\bigr\}\)}{
  \MOOJointRow{\{E\mathbin{\Vert} E\}}{(0,1,0)}{0}{B}{(0,0,P_{1})}{(0,0,M_{1})}
  \MOOJointRow{\{E\mathbin{\Vert} \sigma_{x}\}}{(0,-1,0)}{0}{-B}{(0,0,P_{1})}{(0,0,-M_{1})}
}
\MOOJointClass{2}{c}{\(G_{c}=\bigl\{\)\(\{E\mathbin{\Vert} E\}\),\allowbreak{} \(\{E\mathbin{\Vert} \sigma_{x}\}\),\allowbreak{} \(\{C_{2\perp}\mathbin{\Vert} C_{2z}\}\),\allowbreak{} \(\{C_{2\perp}\mathbin{\Vert} \sigma_{y}\}\)\(\bigr\}\)}{
  \MOOJointRow{\{E\mathbin{\Vert} E\}}{(1,0,0)}{0}{0}{(0,0,P_{1})}{(0,0,0)}
  \MOOJointRow{\{\Theta\mathbin{\Vert} C_{2z}\}}{(-1,0,0)}{0}{0}{(0,0,P_{1})}{(0,0,0)}
}
\MOOJointClass{4}{d}{\(G_{d}=\bigl\{\)\(\{E\mathbin{\Vert} E\}\),\allowbreak{} \(\{C_{2\perp}\mathbin{\Vert} C_{2z}\}\)\(\bigr\}\)}{
  \MOOJointRow{\{E\mathbin{\Vert} E\}}{(n_{x},n_{y},0)}{A}{B}{(0,0,P_{1})}{(0,0,M_{1})}
  \MOOJointRow{\{E\mathbin{\Vert} \sigma_{x}\}}{(n_{x},-n_{y},0)}{-A}{-B}{(0,0,P_{1})}{(0,0,-M_{1})}
  \MOOJointRow{\{\Theta\mathbin{\Vert} C_{2z}\}}{(-n_{x},-n_{y},0)}{A}{-B}{(0,0,P_{1})}{(0,0,-M_{1})}
  \MOOJointRow{\{\Theta\mathbin{\Vert} \sigma_{y}\}}{(-n_{x},n_{y},0)}{-A}{B}{(0,0,P_{1})}{(0,0,M_{1})}
}
\MOOJointClass{4}{e}{\(G_{e}=\bigl\{\)\(\{E\mathbin{\Vert} E\}\),\allowbreak{} \(\{C_{2\perp}\mathbin{\Vert} \sigma_{y}\}\)\(\bigr\}\)}{
  \MOOJointRow{\{E\mathbin{\Vert} E\}}{(n_{x},0,n_{z})}{0}{0}{(P_{2},0,P_{1})}{(0,M_{1},0)}
  \MOOJointRow{\{E\mathbin{\Vert} \sigma_{x}\}}{(n_{x},0,-n_{z})}{0}{0}{(-P_{2},0,P_{1})}{(0,-M_{1},0)}
  \MOOJointRow{\{\Theta\mathbin{\Vert} C_{2z}\}}{(-n_{x},0,n_{z})}{0}{0}{(-P_{2},0,P_{1})}{(0,M_{1},0)}
  \MOOJointRow{\{\Theta\mathbin{\Vert} \sigma_{y}\}}{(-n_{x},0,-n_{z})}{0}{0}{(P_{2},0,P_{1})}{(0,-M_{1},0)}
}
\MOOJointClass{4}{f}{\(G_{f}=\bigl\{\)\(\{E\mathbin{\Vert} E\}\),\allowbreak{} \(\{C_{2\perp}\Theta\mathbin{\Vert} \sigma_{x}\}\)\(\bigr\}\)}{
  \MOOJointRow{\{E\mathbin{\Vert} E\}}{(0,n_{y},n_{z})}{0}{B}{(0,P_{2},P_{1})}{(0,M_{2},M_{1})}
  \MOOJointRow{\{E\mathbin{\Vert} \sigma_{x}\}}{(0,-n_{y},-n_{z})}{0}{-B}{(0,P_{2},P_{1})}{(0,-M_{2},-M_{1})}
  \MOOJointRow{\{\Theta\mathbin{\Vert} C_{2z}\}}{(0,-n_{y},n_{z})}{0}{-B}{(0,-P_{2},P_{1})}{(0,M_{2},-M_{1})}
  \MOOJointRow{\{\Theta\mathbin{\Vert} \sigma_{y}\}}{(0,n_{y},-n_{z})}{0}{B}{(0,-P_{2},P_{1})}{(0,-M_{2},M_{1})}
}
\MOOJointClass{8}{g}{\(G_{g}=\bigl\{\)\(\{E\mathbin{\Vert} E\}\)\(\bigr\}\)}{
  \MOOJointRow{\{E\mathbin{\Vert} E\}}{(n_{x},n_{y},n_{z})}{A}{B}{(P_{3},P_{2},P_{1})}{(M_{3},M_{2},M_{1})}
  \MOOJointRow{\{E\mathbin{\Vert} \sigma_{x}\}}{(n_{x},-n_{y},-n_{z})}{-A}{-B}{(-P_{3},P_{2},P_{1})}{(M_{3},-M_{2},-M_{1})}
  \MOOJointRow{\{\Theta\mathbin{\Vert} C_{2z}\}}{(-n_{x},-n_{y},n_{z})}{A}{-B}{(-P_{3},-P_{2},P_{1})}{(M_{3},M_{2},-M_{1})}
  \MOOJointRow{\{\Theta\mathbin{\Vert} \sigma_{y}\}}{(-n_{x},n_{y},-n_{z})}{-A}{B}{(P_{3},-P_{2},P_{1})}{(M_{3},-M_{2},M_{1})}
  \MOOJointRow{\{C_{2\perp}\Theta\mathbin{\Vert} E\}}{(-n_{x},-n_{y},-n_{z})}{A}{-B}{(P_{3},P_{2},P_{1})}{(-M_{3},-M_{2},-M_{1})}
  \MOOJointRow{\{C_{2\perp}\Theta\mathbin{\Vert} \sigma_{x}\}}{(-n_{x},n_{y},n_{z})}{-A}{B}{(-P_{3},P_{2},P_{1})}{(-M_{3},M_{2},M_{1})}
  \MOOJointRow{\{C_{2\perp}\mathbin{\Vert} C_{2z}\}}{(n_{x},n_{y},-n_{z})}{A}{B}{(-P_{3},-P_{2},P_{1})}{(-M_{3},-M_{2},M_{1})}
  \MOOJointRow{\{C_{2\perp}\mathbin{\Vert} \sigma_{y}\}}{(n_{x},-n_{y},n_{z})}{-A}{-B}{(P_{3},-P_{2},P_{1})}{(-M_{3},M_{2},-M_{1})}
}
\MOOJointEndTable

\MOOJointTable{Wyckoff MOOs and tensorial forms for \mbox{\texttt{25.1.2.2.L}}, \mbox{\texttt{26.1.2.3.L}}, \mbox{\texttt{27.1.2.2.L}}, \mbox{\texttt{28.1.2.3.L}}, \mbox{\texttt{29.1.2.3.L}}, \mbox{\texttt{30.1.2.3.L}}, \mbox{\texttt{31.1.2.3.L}}, \mbox{\texttt{32.1.2.2.L}}, \mbox{\texttt{33.1.2.3.L}}, \mbox{\texttt{34.1.2.2.L}}, \mbox{\texttt{35.1.2.2.L}}, \mbox{\texttt{36.1.2.3.L}}, \mbox{\texttt{37.1.2.2.L}}, \mbox{\texttt{38.1.2.3.L}}, \mbox{\texttt{39.1.2.3.L}}, \mbox{\texttt{40.1.2.3.L}}, \mbox{\texttt{41.1.2.3.L}}, \mbox{\texttt{42.1.2.2.L}}, \mbox{\texttt{43.1.2.2.L}}, \mbox{\texttt{44.1.2.2.L}}, \mbox{\texttt{45.1.2.2.L}}, \mbox{\texttt{46.1.2.3.L}}}{tab:magnetic-orientation-024,tab:moo-responses-024}
\MOOJointClass{2}{a}{\(G_{a}=\bigl\{\)\(\{E\mathbin{\Vert} E\}\),\allowbreak{} \(\{E\mathbin{\Vert} C_{2z}\}\),\allowbreak{} \(\{C_{2\perp}\mathbin{\Vert} \sigma_{y}\}\),\allowbreak{} \(\{C_{2\perp}\mathbin{\Vert} \sigma_{x}\}\)\(\bigr\}\)}{
  \MOOJointRow{\{E\mathbin{\Vert} E\}}{(0,0,1)}{0}{0}{(0,0,P_{1})}{(0,0,0)}
  \MOOJointRow{\{\Theta\mathbin{\Vert} \sigma_{y}\}}{(0,0,-1)}{0}{0}{(0,0,P_{1})}{(0,0,0)}
}
\MOOJointClass{2}{b}{\(G_{b}=\bigl\{\)\(\{E\mathbin{\Vert} E\}\),\allowbreak{} \(\{\Theta\mathbin{\Vert} \sigma_{x}\}\),\allowbreak{} \(\{C_{2\perp}\Theta\mathbin{\Vert} C_{2z}\}\),\allowbreak{} \(\{C_{2\perp}\mathbin{\Vert} \sigma_{y}\}\)\(\bigr\}\)}{
  \MOOJointRow{\{E\mathbin{\Vert} E\}}{(1,0,0)}{0}{0}{(0,0,P_{1})}{(0,M_{1},0)}
  \MOOJointRow{\{E\mathbin{\Vert} C_{2z}\}}{(-1,0,0)}{0}{0}{(0,0,P_{1})}{(0,-M_{1},0)}
}
\MOOJointClass{2}{c}{\(G_{c}=\bigl\{\)\(\{E\mathbin{\Vert} E\}\),\allowbreak{} \(\{\Theta\mathbin{\Vert} \sigma_{y}\}\),\allowbreak{} \(\{C_{2\perp}\Theta\mathbin{\Vert} C_{2z}\}\),\allowbreak{} \(\{C_{2\perp}\mathbin{\Vert} \sigma_{x}\}\)\(\bigr\}\)}{
  \MOOJointRow{\{E\mathbin{\Vert} E\}}{(0,1,0)}{0}{0}{(0,0,P_{1})}{(M_{1},0,0)}
  \MOOJointRow{\{E\mathbin{\Vert} C_{2z}\}}{(0,-1,0)}{0}{0}{(0,0,P_{1})}{(-M_{1},0,0)}
}
\MOOJointClass{4}{d}{\(G_{d}=\bigl\{\)\(\{E\mathbin{\Vert} E\}\),\allowbreak{} \(\{C_{2\perp}\Theta\mathbin{\Vert} C_{2z}\}\)\(\bigr\}\)}{
  \MOOJointRow{\{E\mathbin{\Vert} E\}}{(n_{x},n_{y},0)}{A}{0}{(0,0,P_{1})}{(M_{2},M_{1},0)}
  \MOOJointRow{\{E\mathbin{\Vert} C_{2z}\}}{(-n_{x},-n_{y},0)}{A}{0}{(0,0,P_{1})}{(-M_{2},-M_{1},0)}
  \MOOJointRow{\{\Theta\mathbin{\Vert} \sigma_{y}\}}{(-n_{x},n_{y},0)}{-A}{0}{(0,0,P_{1})}{(M_{2},-M_{1},0)}
  \MOOJointRow{\{\Theta\mathbin{\Vert} \sigma_{x}\}}{(n_{x},-n_{y},0)}{-A}{0}{(0,0,P_{1})}{(-M_{2},M_{1},0)}
}
\MOOJointClass{4}{e}{\(G_{e}=\bigl\{\)\(\{E\mathbin{\Vert} E\}\),\allowbreak{} \(\{C_{2\perp}\mathbin{\Vert} \sigma_{x}\}\)\(\bigr\}\)}{
  \MOOJointRow{\{E\mathbin{\Vert} E\}}{(0,n_{y},n_{z})}{0}{0}{(0,P_{2},P_{1})}{(M_{1},0,0)}
  \MOOJointRow{\{E\mathbin{\Vert} C_{2z}\}}{(0,-n_{y},n_{z})}{0}{0}{(0,-P_{2},P_{1})}{(-M_{1},0,0)}
  \MOOJointRow{\{\Theta\mathbin{\Vert} \sigma_{y}\}}{(0,n_{y},-n_{z})}{0}{0}{(0,-P_{2},P_{1})}{(M_{1},0,0)}
  \MOOJointRow{\{\Theta\mathbin{\Vert} \sigma_{x}\}}{(0,-n_{y},-n_{z})}{0}{0}{(0,P_{2},P_{1})}{(-M_{1},0,0)}
}
\MOOJointClass{4}{f}{\(G_{f}=\bigl\{\)\(\{E\mathbin{\Vert} E\}\),\allowbreak{} \(\{C_{2\perp}\mathbin{\Vert} \sigma_{y}\}\)\(\bigr\}\)}{
  \MOOJointRow{\{E\mathbin{\Vert} E\}}{(n_{x},0,n_{z})}{0}{0}{(P_{2},0,P_{1})}{(0,M_{1},0)}
  \MOOJointRow{\{E\mathbin{\Vert} C_{2z}\}}{(-n_{x},0,n_{z})}{0}{0}{(-P_{2},0,P_{1})}{(0,-M_{1},0)}
  \MOOJointRow{\{\Theta\mathbin{\Vert} \sigma_{y}\}}{(-n_{x},0,-n_{z})}{0}{0}{(P_{2},0,P_{1})}{(0,-M_{1},0)}
  \MOOJointRow{\{\Theta\mathbin{\Vert} \sigma_{x}\}}{(n_{x},0,-n_{z})}{0}{0}{(-P_{2},0,P_{1})}{(0,M_{1},0)}
}
\MOOJointClass{8}{g}{\(G_{g}=\bigl\{\)\(\{E\mathbin{\Vert} E\}\)\(\bigr\}\)}{
  \MOOJointRow{\{E\mathbin{\Vert} E\}}{(n_{x},n_{y},n_{z})}{A}{B}{(P_{3},P_{2},P_{1})}{(M_{3},M_{2},M_{1})}
  \MOOJointRow{\{E\mathbin{\Vert} C_{2z}\}}{(-n_{x},-n_{y},n_{z})}{A}{B}{(-P_{3},-P_{2},P_{1})}{(-M_{3},-M_{2},M_{1})}
  \MOOJointRow{\{\Theta\mathbin{\Vert} \sigma_{y}\}}{(-n_{x},n_{y},-n_{z})}{-A}{B}{(P_{3},-P_{2},P_{1})}{(M_{3},-M_{2},M_{1})}
  \MOOJointRow{\{\Theta\mathbin{\Vert} \sigma_{x}\}}{(n_{x},-n_{y},-n_{z})}{-A}{B}{(-P_{3},P_{2},P_{1})}{(-M_{3},M_{2},M_{1})}
  \MOOJointRow{\{C_{2\perp}\Theta\mathbin{\Vert} E\}}{(-n_{x},-n_{y},-n_{z})}{A}{-B}{(P_{3},P_{2},P_{1})}{(-M_{3},-M_{2},-M_{1})}
  \MOOJointRow{\{C_{2\perp}\Theta\mathbin{\Vert} C_{2z}\}}{(n_{x},n_{y},-n_{z})}{A}{-B}{(-P_{3},-P_{2},P_{1})}{(M_{3},M_{2},-M_{1})}
  \MOOJointRow{\{C_{2\perp}\mathbin{\Vert} \sigma_{y}\}}{(n_{x},-n_{y},n_{z})}{-A}{-B}{(P_{3},-P_{2},P_{1})}{(-M_{3},M_{2},-M_{1})}
  \MOOJointRow{\{C_{2\perp}\mathbin{\Vert} \sigma_{x}\}}{(-n_{x},n_{y},n_{z})}{-A}{-B}{(-P_{3},P_{2},P_{1})}{(M_{3},-M_{2},-M_{1})}
}
\MOOJointEndTable

\MOOJointTable{Wyckoff MOOs and tensorial forms for \mbox{\texttt{25.2.1.1.L}}, \mbox{\texttt{25.2.1.2.L}}, \mbox{\texttt{25.2.1.3.L}}, \mbox{\texttt{25.2.1.4.L}}, \mbox{\texttt{25.2.1.5.L}}, \mbox{\texttt{25.2.1.6.L}}, \mbox{\texttt{25.2.1.7.L}}, \mbox{\texttt{25.2.1.8.L}}, \mbox{\texttt{25.2.1.9.L}}, \mbox{\texttt{26.2.1.1.L}}, \mbox{\texttt{26.2.1.2.L}}, \mbox{\texttt{26.2.1.3.L}}, \mbox{\texttt{26.2.1.4.L}}, \mbox{\texttt{26.2.1.5.L}}, \mbox{\texttt{27.2.1.1.L}}, \mbox{\texttt{27.2.1.2.L}}, \mbox{\texttt{27.2.1.3.L}}, \mbox{\texttt{28.2.1.1.L}}, \mbox{\texttt{28.2.1.2.L}}, \mbox{\texttt{28.2.1.3.L}}, \mbox{\texttt{28.2.1.4.L}}, \mbox{\texttt{28.2.1.5.L}}, \mbox{\texttt{28.2.1.6.L}}, \mbox{\texttt{28.2.1.7.L}}, \mbox{\texttt{28.2.1.8.L}}, \mbox{\texttt{29.2.1.1.L}}, \mbox{\texttt{29.2.1.2.L}}, \mbox{\texttt{30.2.1.1.L}}, \mbox{\texttt{30.2.1.2.L}}, \mbox{\texttt{31.2.1.1.L}}, \mbox{\texttt{31.2.1.2.L}}, \mbox{\texttt{32.2.1.1.L}}, \mbox{\texttt{32.2.1.2.L}}, \mbox{\texttt{32.2.1.3.L}}, \mbox{\texttt{34.2.1.1.L}}, \mbox{\texttt{35.2.1.1.L}}, \mbox{\texttt{35.2.1.2.L}}, \mbox{\texttt{35.2.1.3.L}}, \mbox{\texttt{35.2.1.4.L}}, \mbox{\texttt{35.2.1.5.L}}, \mbox{\texttt{35.2.1.6.L}}, \mbox{\texttt{35.2.1.7.L}}, \mbox{\texttt{35.2.1.8.L}}, \mbox{\texttt{35.2.1.9.L}}, \mbox{\texttt{36.2.1.1.L}}, \mbox{\texttt{36.2.1.2.L}}, \mbox{\texttt{36.2.1.3.L}}, \mbox{\texttt{36.2.1.4.L}}, \mbox{\texttt{37.2.1.1.L}}, \mbox{\texttt{37.2.1.2.L}}, \mbox{\texttt{37.2.1.3.L}}, \mbox{\texttt{38.2.1.1.L}}, \mbox{\texttt{38.2.1.2.L}}, \mbox{\texttt{38.2.1.3.L}}, \mbox{\texttt{38.2.1.4.L}}, \mbox{\texttt{38.2.1.5.L}}, \mbox{\texttt{38.2.1.6.L}}, \mbox{\texttt{38.2.1.7.L}}, \mbox{\texttt{38.2.1.8.L}}, \mbox{\texttt{39.2.1.1.L}}, \mbox{\texttt{39.2.1.2.L}}, \mbox{\texttt{39.2.1.3.L}}, \mbox{\texttt{39.2.1.4.L}}, \mbox{\texttt{39.2.1.5.L}}, \mbox{\texttt{39.2.1.6.L}}, \mbox{\texttt{39.2.1.7.L}}, \mbox{\texttt{39.2.1.8.L}}, \mbox{\texttt{40.2.1.1.L}}, \mbox{\texttt{40.2.1.2.L}}, \mbox{\texttt{40.2.1.3.L}}, \mbox{\texttt{40.2.1.4.L}}, \mbox{\texttt{41.2.1.1.L}}, \mbox{\texttt{41.2.1.2.L}}, \mbox{\texttt{41.2.1.3.L}}, \mbox{\texttt{41.2.1.4.L}}, \mbox{\texttt{42.2.1.1.L}}, \mbox{\texttt{42.2.1.2.L}}, \mbox{\texttt{42.2.1.3.L}}, \mbox{\texttt{42.2.1.4.L}}, \mbox{\texttt{42.2.1.5.L}}, \mbox{\texttt{42.2.1.6.L}}, \mbox{\texttt{42.2.1.7.L}}, \mbox{\texttt{44.2.1.1.L}}, \mbox{\texttt{44.2.1.2.L}}, \mbox{\texttt{44.2.1.3.L}}, \mbox{\texttt{45.2.1.1.L}}, \mbox{\texttt{45.2.1.2.L}}, \mbox{\texttt{45.2.1.3.L}}, \mbox{\texttt{46.2.1.1.L}}, \mbox{\texttt{46.2.1.2.L}}, \mbox{\texttt{46.2.1.3.L}}, \mbox{\texttt{46.2.1.4.L}}}{tab:magnetic-orientation-025,tab:moo-responses-025}
\MOOJointClass{2}{a}{\(G_{a}=\bigl\{\)\(\{E\mathbin{\Vert} E\}\),\allowbreak{} \(\{E\mathbin{\Vert} C_{2z}\}\),\allowbreak{} \(\{\Theta\mathbin{\Vert} E\}\),\allowbreak{} \(\{\Theta\mathbin{\Vert} C_{2z}\}\),\allowbreak{} \(\{C_{2\perp}\Theta\mathbin{\Vert} \sigma_{y}\}\),\allowbreak{} \(\{C_{2\perp}\Theta\mathbin{\Vert} \sigma_{x}\}\),\allowbreak{} \(\{C_{2\perp}\mathbin{\Vert} \sigma_{y}\}\),\allowbreak{} \(\{C_{2\perp}\mathbin{\Vert} \sigma_{x}\}\)\(\bigr\}\)}{
  \MOOJointRow{\{E\mathbin{\Vert} E\}}{(0,0,1)}{0}{0}{(0,0,P_{1})}{(0,0,0)}
  \MOOJointRow{\{E\mathbin{\Vert} \sigma_{y}\}}{(0,0,-1)}{0}{0}{(0,0,P_{1})}{(0,0,0)}
}
\MOOJointClass{2}{b}{\(G_{b}=\bigl\{\)\(\{E\mathbin{\Vert} E\}\),\allowbreak{} \(\{E\mathbin{\Vert} \sigma_{x}\}\),\allowbreak{} \(\{\Theta\mathbin{\Vert} E\}\),\allowbreak{} \(\{\Theta\mathbin{\Vert} \sigma_{x}\}\),\allowbreak{} \(\{C_{2\perp}\Theta\mathbin{\Vert} C_{2z}\}\),\allowbreak{} \(\{C_{2\perp}\Theta\mathbin{\Vert} \sigma_{y}\}\),\allowbreak{} \(\{C_{2\perp}\mathbin{\Vert} C_{2z}\}\),\allowbreak{} \(\{C_{2\perp}\mathbin{\Vert} \sigma_{y}\}\)\(\bigr\}\)}{
  \MOOJointRow{\{E\mathbin{\Vert} E\}}{(1,0,0)}{0}{0}{(0,0,P_{1})}{(0,0,0)}
  \MOOJointRow{\{E\mathbin{\Vert} C_{2z}\}}{(-1,0,0)}{0}{0}{(0,0,P_{1})}{(0,0,0)}
}
\MOOJointClass{2}{c}{\(G_{c}=\bigl\{\)\(\{E\mathbin{\Vert} E\}\),\allowbreak{} \(\{E\mathbin{\Vert} \sigma_{y}\}\),\allowbreak{} \(\{\Theta\mathbin{\Vert} E\}\),\allowbreak{} \(\{\Theta\mathbin{\Vert} \sigma_{y}\}\),\allowbreak{} \(\{C_{2\perp}\Theta\mathbin{\Vert} C_{2z}\}\),\allowbreak{} \(\{C_{2\perp}\Theta\mathbin{\Vert} \sigma_{x}\}\),\allowbreak{} \(\{C_{2\perp}\mathbin{\Vert} C_{2z}\}\),\allowbreak{} \(\{C_{2\perp}\mathbin{\Vert} \sigma_{x}\}\)\(\bigr\}\)}{
  \MOOJointRow{\{E\mathbin{\Vert} E\}}{(0,1,0)}{0}{0}{(0,0,P_{1})}{(0,0,0)}
  \MOOJointRow{\{E\mathbin{\Vert} C_{2z}\}}{(0,-1,0)}{0}{0}{(0,0,P_{1})}{(0,0,0)}
}
\MOOJointClass{4}{d}{\(G_{d}=\bigl\{\)\(\{E\mathbin{\Vert} E\}\),\allowbreak{} \(\{\Theta\mathbin{\Vert} E\}\),\allowbreak{} \(\{C_{2\perp}\Theta\mathbin{\Vert} C_{2z}\}\),\allowbreak{} \(\{C_{2\perp}\mathbin{\Vert} C_{2z}\}\)\(\bigr\}\)}{
  \MOOJointRow{\{E\mathbin{\Vert} E\}}{(n_{x},n_{y},0)}{A}{0}{(0,0,P_{1})}{(0,0,0)}
  \MOOJointRow{\{E\mathbin{\Vert} C_{2z}\}}{(-n_{x},-n_{y},0)}{A}{0}{(0,0,P_{1})}{(0,0,0)}
  \MOOJointRow{\{E\mathbin{\Vert} \sigma_{y}\}}{(-n_{x},n_{y},0)}{-A}{0}{(0,0,P_{1})}{(0,0,0)}
  \MOOJointRow{\{E\mathbin{\Vert} \sigma_{x}\}}{(n_{x},-n_{y},0)}{-A}{0}{(0,0,P_{1})}{(0,0,0)}
}
\MOOJointClass{4}{e}{\(G_{e}=\bigl\{\)\(\{E\mathbin{\Vert} E\}\),\allowbreak{} \(\{\Theta\mathbin{\Vert} E\}\),\allowbreak{} \(\{C_{2\perp}\Theta\mathbin{\Vert} \sigma_{x}\}\),\allowbreak{} \(\{C_{2\perp}\mathbin{\Vert} \sigma_{x}\}\)\(\bigr\}\)}{
  \MOOJointRow{\{E\mathbin{\Vert} E\}}{(0,n_{y},n_{z})}{0}{0}{(0,P_{2},P_{1})}{(0,0,0)}
  \MOOJointRow{\{E\mathbin{\Vert} C_{2z}\}}{(0,-n_{y},n_{z})}{0}{0}{(0,-P_{2},P_{1})}{(0,0,0)}
  \MOOJointRow{\{E\mathbin{\Vert} \sigma_{y}\}}{(0,n_{y},-n_{z})}{0}{0}{(0,-P_{2},P_{1})}{(0,0,0)}
  \MOOJointRow{\{E\mathbin{\Vert} \sigma_{x}\}}{(0,-n_{y},-n_{z})}{0}{0}{(0,P_{2},P_{1})}{(0,0,0)}
}
\MOOJointClass{4}{f}{\(G_{f}=\bigl\{\)\(\{E\mathbin{\Vert} E\}\),\allowbreak{} \(\{\Theta\mathbin{\Vert} E\}\),\allowbreak{} \(\{C_{2\perp}\Theta\mathbin{\Vert} \sigma_{y}\}\),\allowbreak{} \(\{C_{2\perp}\mathbin{\Vert} \sigma_{y}\}\)\(\bigr\}\)}{
  \MOOJointRow{\{E\mathbin{\Vert} E\}}{(n_{x},0,n_{z})}{0}{0}{(P_{2},0,P_{1})}{(0,0,0)}
  \MOOJointRow{\{E\mathbin{\Vert} C_{2z}\}}{(-n_{x},0,n_{z})}{0}{0}{(-P_{2},0,P_{1})}{(0,0,0)}
  \MOOJointRow{\{E\mathbin{\Vert} \sigma_{y}\}}{(-n_{x},0,-n_{z})}{0}{0}{(P_{2},0,P_{1})}{(0,0,0)}
  \MOOJointRow{\{E\mathbin{\Vert} \sigma_{x}\}}{(n_{x},0,-n_{z})}{0}{0}{(-P_{2},0,P_{1})}{(0,0,0)}
}
\MOOJointClass{8}{g}{\(G_{g}=\bigl\{\)\(\{E\mathbin{\Vert} E\}\),\allowbreak{} \(\{\Theta\mathbin{\Vert} E\}\)\(\bigr\}\)}{
  \MOOJointRow{\{E\mathbin{\Vert} E\}}{(n_{x},n_{y},n_{z})}{A}{0}{(P_{3},P_{2},P_{1})}{(0,0,0)}
  \MOOJointRow{\{E\mathbin{\Vert} C_{2z}\}}{(-n_{x},-n_{y},n_{z})}{A}{0}{(-P_{3},-P_{2},P_{1})}{(0,0,0)}
  \MOOJointRow{\{E\mathbin{\Vert} \sigma_{y}\}}{(-n_{x},n_{y},-n_{z})}{-A}{0}{(P_{3},-P_{2},P_{1})}{(0,0,0)}
  \MOOJointRow{\{E\mathbin{\Vert} \sigma_{x}\}}{(n_{x},-n_{y},-n_{z})}{-A}{0}{(-P_{3},P_{2},P_{1})}{(0,0,0)}
  \MOOJointRow{\{C_{2\perp}\Theta\mathbin{\Vert} E\}}{(-n_{x},-n_{y},-n_{z})}{A}{0}{(P_{3},P_{2},P_{1})}{(0,0,0)}
  \MOOJointRow{\{C_{2\perp}\Theta\mathbin{\Vert} C_{2z}\}}{(n_{x},n_{y},-n_{z})}{A}{0}{(-P_{3},-P_{2},P_{1})}{(0,0,0)}
  \MOOJointRow{\{C_{2\perp}\Theta\mathbin{\Vert} \sigma_{y}\}}{(n_{x},-n_{y},n_{z})}{-A}{0}{(P_{3},-P_{2},P_{1})}{(0,0,0)}
  \MOOJointRow{\{C_{2\perp}\Theta\mathbin{\Vert} \sigma_{x}\}}{(-n_{x},n_{y},n_{z})}{-A}{0}{(-P_{3},P_{2},P_{1})}{(0,0,0)}
}
\MOOJointEndTable

\MOOJointTable{Wyckoff MOOs and tensorial forms for \mbox{\texttt{26.1.2.1.L}}, \mbox{\texttt{27.1.2.1.L}}, \mbox{\texttt{28.1.2.1.L}}, \mbox{\texttt{29.1.2.2.L}}, \mbox{\texttt{30.1.2.2.L}}, \mbox{\texttt{31.1.2.1.L}}, \mbox{\texttt{33.1.2.2.L}}, \mbox{\texttt{35.1.2.1.L}}, \mbox{\texttt{36.1.2.1.L}}, \mbox{\texttt{38.1.2.1.L}}, \mbox{\texttt{39.1.2.1.L}}, \mbox{\texttt{40.1.2.1.L}}, \mbox{\texttt{41.1.2.1.L}}, \mbox{\texttt{42.1.2.1.L}}, \mbox{\texttt{43.1.2.1.L}}, \mbox{\texttt{44.1.2.1.L}}, \mbox{\texttt{46.1.2.1.L}}}{tab:magnetic-orientation-026,tab:moo-responses-026}
\MOOJointClass{2}{a}{\(G_{a}=\bigl\{\)\(\{E\mathbin{\Vert} E\}\),\allowbreak{} \(\{\Theta\mathbin{\Vert} C_{2z}\}\),\allowbreak{} \(\{C_{2\perp}\Theta\mathbin{\Vert} \sigma_{y}\}\),\allowbreak{} \(\{C_{2\perp}\mathbin{\Vert} \sigma_{x}\}\)\(\bigr\}\)}{
  \MOOJointRow{\{E\mathbin{\Vert} E\}}{(0,0,1)}{0}{0}{(0,0,P_{1})}{(M_{1},0,0)}
  \MOOJointRow{\{E\mathbin{\Vert} \sigma_{y}\}}{(0,0,-1)}{0}{0}{(0,0,P_{1})}{(-M_{1},0,0)}
}
\MOOJointClass{2}{b}{\(G_{b}=\bigl\{\)\(\{E\mathbin{\Vert} E\}\),\allowbreak{} \(\{\Theta\mathbin{\Vert} \sigma_{x}\}\),\allowbreak{} \(\{C_{2\perp}\Theta\mathbin{\Vert} \sigma_{y}\}\),\allowbreak{} \(\{C_{2\perp}\mathbin{\Vert} C_{2z}\}\)\(\bigr\}\)}{
  \MOOJointRow{\{E\mathbin{\Vert} E\}}{(1,0,0)}{0}{B}{(0,0,P_{1})}{(0,0,M_{1})}
  \MOOJointRow{\{E\mathbin{\Vert} \sigma_{y}\}}{(-1,0,0)}{0}{-B}{(0,0,P_{1})}{(0,0,-M_{1})}
}
\MOOJointClass{2}{c}{\(G_{c}=\bigl\{\)\(\{E\mathbin{\Vert} E\}\),\allowbreak{} \(\{E\mathbin{\Vert} \sigma_{y}\}\),\allowbreak{} \(\{C_{2\perp}\mathbin{\Vert} C_{2z}\}\),\allowbreak{} \(\{C_{2\perp}\mathbin{\Vert} \sigma_{x}\}\)\(\bigr\}\)}{
  \MOOJointRow{\{E\mathbin{\Vert} E\}}{(0,1,0)}{0}{0}{(0,0,P_{1})}{(0,0,0)}
  \MOOJointRow{\{\Theta\mathbin{\Vert} C_{2z}\}}{(0,-1,0)}{0}{0}{(0,0,P_{1})}{(0,0,0)}
}
\MOOJointClass{4}{d}{\(G_{d}=\bigl\{\)\(\{E\mathbin{\Vert} E\}\),\allowbreak{} \(\{C_{2\perp}\mathbin{\Vert} C_{2z}\}\)\(\bigr\}\)}{
  \MOOJointRow{\{E\mathbin{\Vert} E\}}{(n_{x},n_{y},0)}{A}{B}{(0,0,P_{1})}{(0,0,M_{1})}
  \MOOJointRow{\{E\mathbin{\Vert} \sigma_{y}\}}{(-n_{x},n_{y},0)}{-A}{-B}{(0,0,P_{1})}{(0,0,-M_{1})}
  \MOOJointRow{\{\Theta\mathbin{\Vert} C_{2z}\}}{(-n_{x},-n_{y},0)}{A}{-B}{(0,0,P_{1})}{(0,0,-M_{1})}
  \MOOJointRow{\{\Theta\mathbin{\Vert} \sigma_{x}\}}{(n_{x},-n_{y},0)}{-A}{B}{(0,0,P_{1})}{(0,0,M_{1})}
}
\MOOJointClass{4}{e}{\(G_{e}=\bigl\{\)\(\{E\mathbin{\Vert} E\}\),\allowbreak{} \(\{C_{2\perp}\mathbin{\Vert} \sigma_{x}\}\)\(\bigr\}\)}{
  \MOOJointRow{\{E\mathbin{\Vert} E\}}{(0,n_{y},n_{z})}{0}{0}{(0,P_{2},P_{1})}{(M_{1},0,0)}
  \MOOJointRow{\{E\mathbin{\Vert} \sigma_{y}\}}{(0,n_{y},-n_{z})}{0}{0}{(0,-P_{2},P_{1})}{(-M_{1},0,0)}
  \MOOJointRow{\{\Theta\mathbin{\Vert} C_{2z}\}}{(0,-n_{y},n_{z})}{0}{0}{(0,-P_{2},P_{1})}{(M_{1},0,0)}
  \MOOJointRow{\{\Theta\mathbin{\Vert} \sigma_{x}\}}{(0,-n_{y},-n_{z})}{0}{0}{(0,P_{2},P_{1})}{(-M_{1},0,0)}
}
\MOOJointClass{4}{f}{\(G_{f}=\bigl\{\)\(\{E\mathbin{\Vert} E\}\),\allowbreak{} \(\{C_{2\perp}\Theta\mathbin{\Vert} \sigma_{y}\}\)\(\bigr\}\)}{
  \MOOJointRow{\{E\mathbin{\Vert} E\}}{(n_{x},0,n_{z})}{0}{B}{(P_{2},0,P_{1})}{(M_{2},0,M_{1})}
  \MOOJointRow{\{E\mathbin{\Vert} \sigma_{y}\}}{(-n_{x},0,-n_{z})}{0}{-B}{(P_{2},0,P_{1})}{(-M_{2},0,-M_{1})}
  \MOOJointRow{\{\Theta\mathbin{\Vert} C_{2z}\}}{(-n_{x},0,n_{z})}{0}{-B}{(-P_{2},0,P_{1})}{(M_{2},0,-M_{1})}
  \MOOJointRow{\{\Theta\mathbin{\Vert} \sigma_{x}\}}{(n_{x},0,-n_{z})}{0}{B}{(-P_{2},0,P_{1})}{(-M_{2},0,M_{1})}
}
\MOOJointClass{8}{g}{\(G_{g}=\bigl\{\)\(\{E\mathbin{\Vert} E\}\)\(\bigr\}\)}{
  \MOOJointRow{\{E\mathbin{\Vert} E\}}{(n_{x},n_{y},n_{z})}{A}{B}{(P_{3},P_{2},P_{1})}{(M_{3},M_{2},M_{1})}
  \MOOJointRow{\{E\mathbin{\Vert} \sigma_{y}\}}{(-n_{x},n_{y},-n_{z})}{-A}{-B}{(P_{3},-P_{2},P_{1})}{(-M_{3},M_{2},-M_{1})}
  \MOOJointRow{\{\Theta\mathbin{\Vert} C_{2z}\}}{(-n_{x},-n_{y},n_{z})}{A}{-B}{(-P_{3},-P_{2},P_{1})}{(M_{3},M_{2},-M_{1})}
  \MOOJointRow{\{\Theta\mathbin{\Vert} \sigma_{x}\}}{(n_{x},-n_{y},-n_{z})}{-A}{B}{(-P_{3},P_{2},P_{1})}{(-M_{3},M_{2},M_{1})}
  \MOOJointRow{\{C_{2\perp}\Theta\mathbin{\Vert} E\}}{(-n_{x},-n_{y},-n_{z})}{A}{-B}{(P_{3},P_{2},P_{1})}{(-M_{3},-M_{2},-M_{1})}
  \MOOJointRow{\{C_{2\perp}\Theta\mathbin{\Vert} \sigma_{y}\}}{(n_{x},-n_{y},n_{z})}{-A}{B}{(P_{3},-P_{2},P_{1})}{(M_{3},-M_{2},M_{1})}
  \MOOJointRow{\{C_{2\perp}\mathbin{\Vert} C_{2z}\}}{(n_{x},n_{y},-n_{z})}{A}{B}{(-P_{3},-P_{2},P_{1})}{(-M_{3},-M_{2},M_{1})}
  \MOOJointRow{\{C_{2\perp}\mathbin{\Vert} \sigma_{x}\}}{(-n_{x},n_{y},n_{z})}{-A}{-B}{(-P_{3},P_{2},P_{1})}{(M_{3},-M_{2},-M_{1})}
}
\MOOJointEndTable

\MOOJointTable{Wyckoff MOOs and tensorial forms for \mbox{\texttt{47.1.1.1.L}}, \mbox{\texttt{48.1.1.1.L}}, \mbox{\texttt{49.1.1.1.L}}, \mbox{\texttt{50.1.1.1.L}}, \mbox{\texttt{51.1.1.1.L}}, \mbox{\texttt{52.1.1.1.L}}, \mbox{\texttt{53.1.1.1.L}}, \mbox{\texttt{54.1.1.1.L}}, \mbox{\texttt{55.1.1.1.L}}, \mbox{\texttt{56.1.1.1.L}}, \mbox{\texttt{57.1.1.1.L}}, \mbox{\texttt{58.1.1.1.L}}, \mbox{\texttt{59.1.1.1.L}}, \mbox{\texttt{60.1.1.1.L}}, \mbox{\texttt{61.1.1.1.L}}, \mbox{\texttt{62.1.1.1.L}}, \mbox{\texttt{63.1.1.1.L}}, \mbox{\texttt{64.1.1.1.L}}, \mbox{\texttt{65.1.1.1.L}}, \mbox{\texttt{66.1.1.1.L}}, \mbox{\texttt{67.1.1.1.L}}, \mbox{\texttt{68.1.1.1.L}}, \mbox{\texttt{69.1.1.1.L}}, \mbox{\texttt{70.1.1.1.L}}, \mbox{\texttt{71.1.1.1.L}}, \mbox{\texttt{72.1.1.1.L}}, \mbox{\texttt{73.1.1.1.L}}, \mbox{\texttt{74.1.1.1.L}}}{tab:magnetic-orientation-027,tab:moo-responses-027}
\MOOJointClass{2}{a}{\(G_{a}=\bigl\{\)\(\{E\mathbin{\Vert} E\}\),\allowbreak{} \(\{E\mathbin{\Vert} C_{2x}\}\),\allowbreak{} \(\{E\mathbin{\Vert} I\}\),\allowbreak{} \(\{E\mathbin{\Vert} \sigma_{x}\}\),\allowbreak{} \(\{C_{2\perp}\Theta\mathbin{\Vert} C_{2z}\}\),\allowbreak{} \(\{C_{2\perp}\Theta\mathbin{\Vert} C_{2y}\}\),\allowbreak{} \(\{C_{2\perp}\Theta\mathbin{\Vert} \sigma_{z}\}\),\allowbreak{} \(\{C_{2\perp}\Theta\mathbin{\Vert} \sigma_{y}\}\)\(\bigr\}\)}{
  \MOOJointRow{\{E\mathbin{\Vert} E\}}{(1,0,0)}{0}{0}{(0,0,0)}{(M_{1},0,0)}
  \MOOJointRow{\{E\mathbin{\Vert} C_{2z}\}}{(-1,0,0)}{0}{0}{(0,0,0)}{(-M_{1},0,0)}
}
\MOOJointClass{2}{b}{\(G_{b}=\bigl\{\)\(\{E\mathbin{\Vert} E\}\),\allowbreak{} \(\{E\mathbin{\Vert} C_{2z}\}\),\allowbreak{} \(\{E\mathbin{\Vert} I\}\),\allowbreak{} \(\{E\mathbin{\Vert} \sigma_{z}\}\),\allowbreak{} \(\{C_{2\perp}\Theta\mathbin{\Vert} C_{2y}\}\),\allowbreak{} \(\{C_{2\perp}\Theta\mathbin{\Vert} C_{2x}\}\),\allowbreak{} \(\{C_{2\perp}\Theta\mathbin{\Vert} \sigma_{y}\}\),\allowbreak{} \(\{C_{2\perp}\Theta\mathbin{\Vert} \sigma_{x}\}\)\(\bigr\}\)}{
  \MOOJointRow{\{E\mathbin{\Vert} E\}}{(0,0,1)}{0}{0}{(0,0,0)}{(0,0,M_{1})}
  \MOOJointRow{\{E\mathbin{\Vert} C_{2y}\}}{(0,0,-1)}{0}{0}{(0,0,0)}{(0,0,-M_{1})}
}
\MOOJointClass{2}{c}{\(G_{c}=\bigl\{\)\(\{E\mathbin{\Vert} E\}\),\allowbreak{} \(\{E\mathbin{\Vert} C_{2y}\}\),\allowbreak{} \(\{E\mathbin{\Vert} I\}\),\allowbreak{} \(\{E\mathbin{\Vert} \sigma_{y}\}\),\allowbreak{} \(\{C_{2\perp}\Theta\mathbin{\Vert} C_{2z}\}\),\allowbreak{} \(\{C_{2\perp}\Theta\mathbin{\Vert} C_{2x}\}\),\allowbreak{} \(\{C_{2\perp}\Theta\mathbin{\Vert} \sigma_{z}\}\),\allowbreak{} \(\{C_{2\perp}\Theta\mathbin{\Vert} \sigma_{x}\}\)\(\bigr\}\)}{
  \MOOJointRow{\{E\mathbin{\Vert} E\}}{(0,1,0)}{0}{0}{(0,0,0)}{(0,M_{1},0)}
  \MOOJointRow{\{E\mathbin{\Vert} C_{2z}\}}{(0,-1,0)}{0}{0}{(0,0,0)}{(0,-M_{1},0)}
}
\MOOJointClass{4}{d}{\(G_{d}=\bigl\{\)\(\{E\mathbin{\Vert} E\}\),\allowbreak{} \(\{E\mathbin{\Vert} I\}\),\allowbreak{} \(\{C_{2\perp}\Theta\mathbin{\Vert} C_{2x}\}\),\allowbreak{} \(\{C_{2\perp}\Theta\mathbin{\Vert} \sigma_{x}\}\)\(\bigr\}\)}{
  \MOOJointRow{\{E\mathbin{\Vert} E\}}{(0,n_{y},n_{z})}{0}{0}{(0,0,0)}{(0,M_{2},M_{1})}
  \MOOJointRow{\{E\mathbin{\Vert} C_{2z}\}}{(0,-n_{y},n_{z})}{0}{0}{(0,0,0)}{(0,-M_{2},M_{1})}
  \MOOJointRow{\{E\mathbin{\Vert} C_{2y}\}}{(0,n_{y},-n_{z})}{0}{0}{(0,0,0)}{(0,M_{2},-M_{1})}
  \MOOJointRow{\{E\mathbin{\Vert} C_{2x}\}}{(0,-n_{y},-n_{z})}{0}{0}{(0,0,0)}{(0,-M_{2},-M_{1})}
}
\MOOJointClass{4}{e}{\(G_{e}=\bigl\{\)\(\{E\mathbin{\Vert} E\}\),\allowbreak{} \(\{E\mathbin{\Vert} I\}\),\allowbreak{} \(\{C_{2\perp}\Theta\mathbin{\Vert} C_{2z}\}\),\allowbreak{} \(\{C_{2\perp}\Theta\mathbin{\Vert} \sigma_{z}\}\)\(\bigr\}\)}{
  \MOOJointRow{\{E\mathbin{\Vert} E\}}{(n_{x},n_{y},0)}{0}{0}{(0,0,0)}{(M_{2},M_{1},0)}
  \MOOJointRow{\{E\mathbin{\Vert} C_{2z}\}}{(-n_{x},-n_{y},0)}{0}{0}{(0,0,0)}{(-M_{2},-M_{1},0)}
  \MOOJointRow{\{E\mathbin{\Vert} C_{2y}\}}{(-n_{x},n_{y},0)}{0}{0}{(0,0,0)}{(-M_{2},M_{1},0)}
  \MOOJointRow{\{E\mathbin{\Vert} C_{2x}\}}{(n_{x},-n_{y},0)}{0}{0}{(0,0,0)}{(M_{2},-M_{1},0)}
}
\MOOJointClass{4}{f}{\(G_{f}=\bigl\{\)\(\{E\mathbin{\Vert} E\}\),\allowbreak{} \(\{E\mathbin{\Vert} I\}\),\allowbreak{} \(\{C_{2\perp}\Theta\mathbin{\Vert} C_{2y}\}\),\allowbreak{} \(\{C_{2\perp}\Theta\mathbin{\Vert} \sigma_{y}\}\)\(\bigr\}\)}{
  \MOOJointRow{\{E\mathbin{\Vert} E\}}{(n_{x},0,n_{z})}{0}{0}{(0,0,0)}{(M_{2},0,M_{1})}
  \MOOJointRow{\{E\mathbin{\Vert} C_{2z}\}}{(-n_{x},0,n_{z})}{0}{0}{(0,0,0)}{(-M_{2},0,M_{1})}
  \MOOJointRow{\{E\mathbin{\Vert} C_{2y}\}}{(-n_{x},0,-n_{z})}{0}{0}{(0,0,0)}{(-M_{2},0,-M_{1})}
  \MOOJointRow{\{E\mathbin{\Vert} C_{2x}\}}{(n_{x},0,-n_{z})}{0}{0}{(0,0,0)}{(M_{2},0,-M_{1})}
}
\MOOJointClass{8}{g}{\(G_{g}=\bigl\{\)\(\{E\mathbin{\Vert} E\}\),\allowbreak{} \(\{E\mathbin{\Vert} I\}\)\(\bigr\}\)}{
  \MOOJointRow{\{E\mathbin{\Vert} E\}}{(n_{x},n_{y},n_{z})}{0}{0}{(0,0,0)}{(M_{3},M_{2},M_{1})}
  \MOOJointRow{\{E\mathbin{\Vert} C_{2z}\}}{(-n_{x},-n_{y},n_{z})}{0}{0}{(0,0,0)}{(-M_{3},-M_{2},M_{1})}
  \MOOJointRow{\{E\mathbin{\Vert} C_{2y}\}}{(-n_{x},n_{y},-n_{z})}{0}{0}{(0,0,0)}{(-M_{3},M_{2},-M_{1})}
  \MOOJointRow{\{E\mathbin{\Vert} C_{2x}\}}{(n_{x},-n_{y},-n_{z})}{0}{0}{(0,0,0)}{(M_{3},-M_{2},-M_{1})}
  \MOOJointRow{\{C_{2\perp}\Theta\mathbin{\Vert} E\}}{(-n_{x},-n_{y},-n_{z})}{0}{0}{(0,0,0)}{(-M_{3},-M_{2},-M_{1})}
  \MOOJointRow{\{C_{2\perp}\Theta\mathbin{\Vert} C_{2z}\}}{(n_{x},n_{y},-n_{z})}{0}{0}{(0,0,0)}{(M_{3},M_{2},-M_{1})}
  \MOOJointRow{\{C_{2\perp}\Theta\mathbin{\Vert} C_{2y}\}}{(n_{x},-n_{y},n_{z})}{0}{0}{(0,0,0)}{(M_{3},-M_{2},M_{1})}
  \MOOJointRow{\{C_{2\perp}\Theta\mathbin{\Vert} C_{2x}\}}{(-n_{x},n_{y},n_{z})}{0}{0}{(0,0,0)}{(-M_{3},M_{2},M_{1})}
}
\MOOJointEndTable

\MOOJointTable{Wyckoff MOOs and tensorial forms for \mbox{\texttt{47.1.2.1.L}}, \mbox{\texttt{48.1.2.1.L}}, \mbox{\texttt{50.1.2.2.L}}, \mbox{\texttt{51.1.2.1.L}}, \mbox{\texttt{52.1.2.2.L}}, \mbox{\texttt{53.1.2.3.L}}, \mbox{\texttt{54.1.2.1.L}}, \mbox{\texttt{56.1.2.1.L}}, \mbox{\texttt{57.1.2.3.L}}, \mbox{\texttt{60.1.2.2.L}}, \mbox{\texttt{61.1.2.1.L}}, \mbox{\texttt{62.1.2.1.L}}, \mbox{\texttt{63.1.2.2.L}}, \mbox{\texttt{64.1.2.2.L}}, \mbox{\texttt{66.1.2.1.L}}, \mbox{\texttt{67.1.2.1.L}}, \mbox{\texttt{68.1.2.1.L}}, \mbox{\texttt{69.1.2.1.L}}, \mbox{\texttt{70.1.2.1.L}}, \mbox{\texttt{72.1.2.1.L}}, \mbox{\texttt{74.1.2.1.L}}}{tab:magnetic-orientation-028,tab:magnetic-orientation-036,tab:moo-responses-028,tab:moo-responses-036}
\MOOJointClass{2}{a}{\(G_{a}=\bigl\{\)\(\{E\mathbin{\Vert} E\}\),\allowbreak{} \(\{E\mathbin{\Vert} \sigma_{z}\}\),\allowbreak{} \(\{\Theta\mathbin{\Vert} C_{2z}\}\),\allowbreak{} \(\{\Theta\mathbin{\Vert} I\}\),\allowbreak{} \(\{C_{2\perp}\Theta\mathbin{\Vert} C_{2y}\}\),\allowbreak{} \(\{C_{2\perp}\Theta\mathbin{\Vert} \sigma_{x}\}\),\allowbreak{} \(\{C_{2\perp}\mathbin{\Vert} C_{2x}\}\),\allowbreak{} \(\{C_{2\perp}\mathbin{\Vert} \sigma_{y}\}\)\(\bigr\}\)}{
  \MOOJointRow{\{E\mathbin{\Vert} E\}}{(0,0,1)}{0}{0}{(0,0,0)}{(0,0,0)}
  \MOOJointRow{\{E\mathbin{\Vert} C_{2y}\}}{(0,0,-1)}{0}{0}{(0,0,0)}{(0,0,0)}
}
\MOOJointClass{2}{b}{\(G_{b}=\bigl\{\)\(\{E\mathbin{\Vert} E\}\),\allowbreak{} \(\{E\mathbin{\Vert} C_{2y}\}\),\allowbreak{} \(\{\Theta\mathbin{\Vert} \sigma_{y}\}\),\allowbreak{} \(\{\Theta\mathbin{\Vert} I\}\),\allowbreak{} \(\{C_{2\perp}\Theta\mathbin{\Vert} \sigma_{x}\}\),\allowbreak{} \(\{C_{2\perp}\Theta\mathbin{\Vert} \sigma_{z}\}\),\allowbreak{} \(\{C_{2\perp}\mathbin{\Vert} C_{2z}\}\),\allowbreak{} \(\{C_{2\perp}\mathbin{\Vert} C_{2x}\}\)\(\bigr\}\)}{
  \MOOJointRow{\{E\mathbin{\Vert} E\}}{(0,1,0)}{0}{B}{(0,0,0)}{(0,0,0)}
  \MOOJointRow{\{E\mathbin{\Vert} \sigma_{x}\}}{(0,-1,0)}{0}{-B}{(0,0,0)}{(0,0,0)}
}
\MOOJointClass{2}{c}{\(G_{c}=\bigl\{\)\(\{E\mathbin{\Vert} E\}\),\allowbreak{} \(\{E\mathbin{\Vert} \sigma_{x}\}\),\allowbreak{} \(\{\Theta\mathbin{\Vert} C_{2x}\}\),\allowbreak{} \(\{\Theta\mathbin{\Vert} I\}\),\allowbreak{} \(\{C_{2\perp}\Theta\mathbin{\Vert} C_{2y}\}\),\allowbreak{} \(\{C_{2\perp}\Theta\mathbin{\Vert} \sigma_{z}\}\),\allowbreak{} \(\{C_{2\perp}\mathbin{\Vert} C_{2z}\}\),\allowbreak{} \(\{C_{2\perp}\mathbin{\Vert} \sigma_{y}\}\)\(\bigr\}\)}{
  \MOOJointRow{\{E\mathbin{\Vert} E\}}{(1,0,0)}{0}{0}{(0,0,0)}{(0,0,0)}
  \MOOJointRow{\{E\mathbin{\Vert} C_{2y}\}}{(-1,0,0)}{0}{0}{(0,0,0)}{(0,0,0)}
}
\MOOJointClass{4}{d}{\(G_{d}=\bigl\{\)\(\{E\mathbin{\Vert} E\}\),\allowbreak{} \(\{\Theta\mathbin{\Vert} I\}\),\allowbreak{} \(\{C_{2\perp}\Theta\mathbin{\Vert} \sigma_{z}\}\),\allowbreak{} \(\{C_{2\perp}\mathbin{\Vert} C_{2z}\}\)\(\bigr\}\)}{
  \MOOJointRow{\{E\mathbin{\Vert} E\}}{(n_{x},n_{y},0)}{0}{B}{(0,0,0)}{(0,0,0)}
  \MOOJointRow{\{E\mathbin{\Vert} C_{2y}\}}{(-n_{x},n_{y},0)}{0}{B}{(0,0,0)}{(0,0,0)}
  \MOOJointRow{\{E\mathbin{\Vert} \sigma_{x}\}}{(n_{x},-n_{y},0)}{0}{-B}{(0,0,0)}{(0,0,0)}
  \MOOJointRow{\{E\mathbin{\Vert} \sigma_{z}\}}{(-n_{x},-n_{y},0)}{0}{-B}{(0,0,0)}{(0,0,0)}
}
\MOOJointClass{4}{e}{\(G_{e}=\bigl\{\)\(\{E\mathbin{\Vert} E\}\),\allowbreak{} \(\{\Theta\mathbin{\Vert} I\}\),\allowbreak{} \(\{C_{2\perp}\Theta\mathbin{\Vert} C_{2y}\}\),\allowbreak{} \(\{C_{2\perp}\mathbin{\Vert} \sigma_{y}\}\)\(\bigr\}\)}{
  \MOOJointRow{\{E\mathbin{\Vert} E\}}{(n_{x},0,n_{z})}{0}{0}{(0,0,0)}{(0,0,0)}
  \MOOJointRow{\{E\mathbin{\Vert} C_{2y}\}}{(-n_{x},0,-n_{z})}{0}{0}{(0,0,0)}{(0,0,0)}
  \MOOJointRow{\{E\mathbin{\Vert} \sigma_{x}\}}{(n_{x},0,-n_{z})}{0}{0}{(0,0,0)}{(0,0,0)}
  \MOOJointRow{\{E\mathbin{\Vert} \sigma_{z}\}}{(-n_{x},0,n_{z})}{0}{0}{(0,0,0)}{(0,0,0)}
}
\MOOJointClass{4}{f}{\(G_{f}=\bigl\{\)\(\{E\mathbin{\Vert} E\}\),\allowbreak{} \(\{\Theta\mathbin{\Vert} I\}\),\allowbreak{} \(\{C_{2\perp}\Theta\mathbin{\Vert} \sigma_{x}\}\),\allowbreak{} \(\{C_{2\perp}\mathbin{\Vert} C_{2x}\}\)\(\bigr\}\)}{
  \MOOJointRow{\{E\mathbin{\Vert} E\}}{(0,n_{y},n_{z})}{0}{B}{(0,0,0)}{(0,0,0)}
  \MOOJointRow{\{E\mathbin{\Vert} C_{2y}\}}{(0,n_{y},-n_{z})}{0}{B}{(0,0,0)}{(0,0,0)}
  \MOOJointRow{\{E\mathbin{\Vert} \sigma_{x}\}}{(0,-n_{y},-n_{z})}{0}{-B}{(0,0,0)}{(0,0,0)}
  \MOOJointRow{\{E\mathbin{\Vert} \sigma_{z}\}}{(0,-n_{y},n_{z})}{0}{-B}{(0,0,0)}{(0,0,0)}
}
\MOOJointClass{8}{g}{\(G_{g}=\bigl\{\)\(\{E\mathbin{\Vert} E\}\),\allowbreak{} \(\{\Theta\mathbin{\Vert} I\}\)\(\bigr\}\)}{
  \MOOJointRow{\{E\mathbin{\Vert} E\}}{(n_{x},n_{y},n_{z})}{0}{B}{(0,0,0)}{(0,0,0)}
  \MOOJointRow{\{E\mathbin{\Vert} C_{2y}\}}{(-n_{x},n_{y},-n_{z})}{0}{B}{(0,0,0)}{(0,0,0)}
  \MOOJointRow{\{E\mathbin{\Vert} \sigma_{x}\}}{(n_{x},-n_{y},-n_{z})}{0}{-B}{(0,0,0)}{(0,0,0)}
  \MOOJointRow{\{E\mathbin{\Vert} \sigma_{z}\}}{(-n_{x},-n_{y},n_{z})}{0}{-B}{(0,0,0)}{(0,0,0)}
  \MOOJointRow{\{C_{2\perp}\Theta\mathbin{\Vert} E\}}{(-n_{x},-n_{y},-n_{z})}{0}{-B}{(0,0,0)}{(0,0,0)}
  \MOOJointRow{\{C_{2\perp}\Theta\mathbin{\Vert} C_{2y}\}}{(n_{x},-n_{y},n_{z})}{0}{-B}{(0,0,0)}{(0,0,0)}
  \MOOJointRow{\{C_{2\perp}\Theta\mathbin{\Vert} \sigma_{x}\}}{(-n_{x},n_{y},n_{z})}{0}{B}{(0,0,0)}{(0,0,0)}
  \MOOJointRow{\{C_{2\perp}\Theta\mathbin{\Vert} \sigma_{z}\}}{(n_{x},n_{y},-n_{z})}{0}{B}{(0,0,0)}{(0,0,0)}
}
\MOOJointEndTable

\MOOJointTable{Wyckoff MOOs and tensorial forms for \mbox{\texttt{47.1.2.2.L}}, \mbox{\texttt{48.1.2.2.L}}, \mbox{\texttt{49.1.2.3.L}}, \mbox{\texttt{50.1.2.3.L}}, \mbox{\texttt{51.1.2.4.L}}, \mbox{\texttt{52.1.2.4.L}}, \mbox{\texttt{53.1.2.4.L}}, \mbox{\texttt{54.1.2.4.L}}, \mbox{\texttt{55.1.2.3.L}}, \mbox{\texttt{56.1.2.3.L}}, \mbox{\texttt{57.1.2.4.L}}, \mbox{\texttt{58.1.2.3.L}}, \mbox{\texttt{59.1.2.3.L}}, \mbox{\texttt{60.1.2.4.L}}, \mbox{\texttt{61.1.2.2.L}}, \mbox{\texttt{62.1.2.4.L}}, \mbox{\texttt{63.1.2.4.L}}, \mbox{\texttt{64.1.2.4.L}}, \mbox{\texttt{65.1.2.3.L}}, \mbox{\texttt{66.1.2.3.L}}, \mbox{\texttt{67.1.2.3.L}}, \mbox{\texttt{68.1.2.3.L}}, \mbox{\texttt{69.1.2.2.L}}, \mbox{\texttt{70.1.2.2.L}}, \mbox{\texttt{71.1.2.2.L}}, \mbox{\texttt{72.1.2.3.L}}, \mbox{\texttt{73.1.2.2.L}}, \mbox{\texttt{74.1.2.3.L}}}{tab:magnetic-orientation-029,tab:magnetic-orientation-038,tab:magnetic-orientation-039,tab:moo-responses-029,tab:moo-responses-038,tab:moo-responses-039}
\MOOJointClass{2}{a}{\(G_{a}=\bigl\{\)\(\{E\mathbin{\Vert} E\}\),\allowbreak{} \(\{E\mathbin{\Vert} C_{2x}\}\),\allowbreak{} \(\{\Theta\mathbin{\Vert} I\}\),\allowbreak{} \(\{\Theta\mathbin{\Vert} \sigma_{x}\}\),\allowbreak{} \(\{C_{2\perp}\Theta\mathbin{\Vert} C_{2z}\}\),\allowbreak{} \(\{C_{2\perp}\Theta\mathbin{\Vert} C_{2y}\}\),\allowbreak{} \(\{C_{2\perp}\mathbin{\Vert} \sigma_{z}\}\),\allowbreak{} \(\{C_{2\perp}\mathbin{\Vert} \sigma_{y}\}\)\(\bigr\}\)}{
  \MOOJointRow{\{E\mathbin{\Vert} E\}}{(1,0,0)}{0}{0}{(0,0,0)}{(0,0,0)}
  \MOOJointRow{\{E\mathbin{\Vert} C_{2z}\}}{(-1,0,0)}{0}{0}{(0,0,0)}{(0,0,0)}
}
\MOOJointClass{2}{b}{\(G_{b}=\bigl\{\)\(\{E\mathbin{\Vert} E\}\),\allowbreak{} \(\{E\mathbin{\Vert} C_{2z}\}\),\allowbreak{} \(\{\Theta\mathbin{\Vert} I\}\),\allowbreak{} \(\{\Theta\mathbin{\Vert} \sigma_{z}\}\),\allowbreak{} \(\{C_{2\perp}\Theta\mathbin{\Vert} C_{2y}\}\),\allowbreak{} \(\{C_{2\perp}\Theta\mathbin{\Vert} C_{2x}\}\),\allowbreak{} \(\{C_{2\perp}\mathbin{\Vert} \sigma_{y}\}\),\allowbreak{} \(\{C_{2\perp}\mathbin{\Vert} \sigma_{x}\}\)\(\bigr\}\)}{
  \MOOJointRow{\{E\mathbin{\Vert} E\}}{(0,0,1)}{0}{0}{(0,0,0)}{(0,0,0)}
  \MOOJointRow{\{E\mathbin{\Vert} C_{2y}\}}{(0,0,-1)}{0}{0}{(0,0,0)}{(0,0,0)}
}
\MOOJointClass{2}{c}{\(G_{c}=\bigl\{\)\(\{E\mathbin{\Vert} E\}\),\allowbreak{} \(\{E\mathbin{\Vert} C_{2y}\}\),\allowbreak{} \(\{\Theta\mathbin{\Vert} I\}\),\allowbreak{} \(\{\Theta\mathbin{\Vert} \sigma_{y}\}\),\allowbreak{} \(\{C_{2\perp}\Theta\mathbin{\Vert} C_{2z}\}\),\allowbreak{} \(\{C_{2\perp}\Theta\mathbin{\Vert} C_{2x}\}\),\allowbreak{} \(\{C_{2\perp}\mathbin{\Vert} \sigma_{z}\}\),\allowbreak{} \(\{C_{2\perp}\mathbin{\Vert} \sigma_{x}\}\)\(\bigr\}\)}{
  \MOOJointRow{\{E\mathbin{\Vert} E\}}{(0,1,0)}{0}{0}{(0,0,0)}{(0,0,0)}
  \MOOJointRow{\{E\mathbin{\Vert} C_{2z}\}}{(0,-1,0)}{0}{0}{(0,0,0)}{(0,0,0)}
}
\MOOJointClass{4}{d}{\(G_{d}=\bigl\{\)\(\{E\mathbin{\Vert} E\}\),\allowbreak{} \(\{\Theta\mathbin{\Vert} I\}\),\allowbreak{} \(\{C_{2\perp}\Theta\mathbin{\Vert} C_{2x}\}\),\allowbreak{} \(\{C_{2\perp}\mathbin{\Vert} \sigma_{x}\}\)\(\bigr\}\)}{
  \MOOJointRow{\{E\mathbin{\Vert} E\}}{(0,n_{y},n_{z})}{0}{0}{(0,0,0)}{(0,0,0)}
  \MOOJointRow{\{E\mathbin{\Vert} C_{2z}\}}{(0,-n_{y},n_{z})}{0}{0}{(0,0,0)}{(0,0,0)}
  \MOOJointRow{\{E\mathbin{\Vert} C_{2y}\}}{(0,n_{y},-n_{z})}{0}{0}{(0,0,0)}{(0,0,0)}
  \MOOJointRow{\{E\mathbin{\Vert} C_{2x}\}}{(0,-n_{y},-n_{z})}{0}{0}{(0,0,0)}{(0,0,0)}
}
\MOOJointClass{4}{e}{\(G_{e}=\bigl\{\)\(\{E\mathbin{\Vert} E\}\),\allowbreak{} \(\{\Theta\mathbin{\Vert} I\}\),\allowbreak{} \(\{C_{2\perp}\Theta\mathbin{\Vert} C_{2z}\}\),\allowbreak{} \(\{C_{2\perp}\mathbin{\Vert} \sigma_{z}\}\)\(\bigr\}\)}{
  \MOOJointRow{\{E\mathbin{\Vert} E\}}{(n_{x},n_{y},0)}{0}{0}{(0,0,0)}{(0,0,0)}
  \MOOJointRow{\{E\mathbin{\Vert} C_{2z}\}}{(-n_{x},-n_{y},0)}{0}{0}{(0,0,0)}{(0,0,0)}
  \MOOJointRow{\{E\mathbin{\Vert} C_{2y}\}}{(-n_{x},n_{y},0)}{0}{0}{(0,0,0)}{(0,0,0)}
  \MOOJointRow{\{E\mathbin{\Vert} C_{2x}\}}{(n_{x},-n_{y},0)}{0}{0}{(0,0,0)}{(0,0,0)}
}
\MOOJointClass{4}{f}{\(G_{f}=\bigl\{\)\(\{E\mathbin{\Vert} E\}\),\allowbreak{} \(\{\Theta\mathbin{\Vert} I\}\),\allowbreak{} \(\{C_{2\perp}\Theta\mathbin{\Vert} C_{2y}\}\),\allowbreak{} \(\{C_{2\perp}\mathbin{\Vert} \sigma_{y}\}\)\(\bigr\}\)}{
  \MOOJointRow{\{E\mathbin{\Vert} E\}}{(n_{x},0,n_{z})}{0}{0}{(0,0,0)}{(0,0,0)}
  \MOOJointRow{\{E\mathbin{\Vert} C_{2z}\}}{(-n_{x},0,n_{z})}{0}{0}{(0,0,0)}{(0,0,0)}
  \MOOJointRow{\{E\mathbin{\Vert} C_{2y}\}}{(-n_{x},0,-n_{z})}{0}{0}{(0,0,0)}{(0,0,0)}
  \MOOJointRow{\{E\mathbin{\Vert} C_{2x}\}}{(n_{x},0,-n_{z})}{0}{0}{(0,0,0)}{(0,0,0)}
}
\MOOJointClass{8}{g}{\(G_{g}=\bigl\{\)\(\{E\mathbin{\Vert} E\}\),\allowbreak{} \(\{\Theta\mathbin{\Vert} I\}\)\(\bigr\}\)}{
  \MOOJointRow{\{E\mathbin{\Vert} E\}}{(n_{x},n_{y},n_{z})}{0}{B}{(0,0,0)}{(0,0,0)}
  \MOOJointRow{\{E\mathbin{\Vert} C_{2z}\}}{(-n_{x},-n_{y},n_{z})}{0}{B}{(0,0,0)}{(0,0,0)}
  \MOOJointRow{\{E\mathbin{\Vert} C_{2y}\}}{(-n_{x},n_{y},-n_{z})}{0}{B}{(0,0,0)}{(0,0,0)}
  \MOOJointRow{\{E\mathbin{\Vert} C_{2x}\}}{(n_{x},-n_{y},-n_{z})}{0}{B}{(0,0,0)}{(0,0,0)}
  \MOOJointRow{\{C_{2\perp}\Theta\mathbin{\Vert} E\}}{(-n_{x},-n_{y},-n_{z})}{0}{-B}{(0,0,0)}{(0,0,0)}
  \MOOJointRow{\{C_{2\perp}\Theta\mathbin{\Vert} C_{2z}\}}{(n_{x},n_{y},-n_{z})}{0}{-B}{(0,0,0)}{(0,0,0)}
  \MOOJointRow{\{C_{2\perp}\Theta\mathbin{\Vert} C_{2y}\}}{(n_{x},-n_{y},n_{z})}{0}{-B}{(0,0,0)}{(0,0,0)}
  \MOOJointRow{\{C_{2\perp}\Theta\mathbin{\Vert} C_{2x}\}}{(-n_{x},n_{y},n_{z})}{0}{-B}{(0,0,0)}{(0,0,0)}
}
\MOOJointEndTable

\MOOJointTable{Wyckoff MOOs and tensorial forms for \mbox{\texttt{47.1.2.3.L}}, \mbox{\texttt{49.1.2.5.L}}, \mbox{\texttt{50.1.2.5.L}}, \mbox{\texttt{51.1.2.5.L}}, \mbox{\texttt{52.1.2.7.L}}, \mbox{\texttt{53.1.2.5.L}}, \mbox{\texttt{54.1.2.6.L}}, \mbox{\texttt{55.1.2.5.L}}, \mbox{\texttt{56.1.2.5.L}}, \mbox{\texttt{57.1.2.7.L}}, \mbox{\texttt{58.1.2.5.L}}, \mbox{\texttt{59.1.2.4.L}}, \mbox{\texttt{60.1.2.6.L}}, \mbox{\texttt{62.1.2.5.L}}, \mbox{\texttt{63.1.2.7.L}}, \mbox{\texttt{64.1.2.6.L}}, \mbox{\texttt{65.1.2.5.L}}, \mbox{\texttt{66.1.2.5.L}}, \mbox{\texttt{67.1.2.4.L}}, \mbox{\texttt{68.1.2.5.L}}, \mbox{\texttt{72.1.2.5.L}}, \mbox{\texttt{74.1.2.4.L}}}{tab:magnetic-orientation-030,tab:moo-responses-030}
\MOOJointClass{2}{a}{\(G_{a}=\bigl\{\)\(\{E\mathbin{\Vert} E\}\),\allowbreak{} \(\{E\mathbin{\Vert} I\}\),\allowbreak{} \(\{\Theta\mathbin{\Vert} C_{2x}\}\),\allowbreak{} \(\{\Theta\mathbin{\Vert} \sigma_{x}\}\),\allowbreak{} \(\{C_{2\perp}\Theta\mathbin{\Vert} C_{2z}\}\),\allowbreak{} \(\{C_{2\perp}\Theta\mathbin{\Vert} \sigma_{z}\}\),\allowbreak{} \(\{C_{2\perp}\mathbin{\Vert} C_{2y}\}\),\allowbreak{} \(\{C_{2\perp}\mathbin{\Vert} \sigma_{y}\}\)\(\bigr\}\)}{
  \MOOJointRow{\{E\mathbin{\Vert} E\}}{(1,0,0)}{0}{0}{(0,0,0)}{(0,M_{1},0)}
  \MOOJointRow{\{E\mathbin{\Vert} C_{2z}\}}{(-1,0,0)}{0}{0}{(0,0,0)}{(0,-M_{1},0)}
}
\MOOJointClass{2}{b}{\(G_{b}=\bigl\{\)\(\{E\mathbin{\Vert} E\}\),\allowbreak{} \(\{E\mathbin{\Vert} C_{2z}\}\),\allowbreak{} \(\{E\mathbin{\Vert} I\}\),\allowbreak{} \(\{E\mathbin{\Vert} \sigma_{z}\}\),\allowbreak{} \(\{C_{2\perp}\mathbin{\Vert} C_{2y}\}\),\allowbreak{} \(\{C_{2\perp}\mathbin{\Vert} C_{2x}\}\),\allowbreak{} \(\{C_{2\perp}\mathbin{\Vert} \sigma_{y}\}\),\allowbreak{} \(\{C_{2\perp}\mathbin{\Vert} \sigma_{x}\}\)\(\bigr\}\)}{
  \MOOJointRow{\{E\mathbin{\Vert} E\}}{(0,0,1)}{0}{0}{(0,0,0)}{(0,0,0)}
  \MOOJointRow{\{\Theta\mathbin{\Vert} C_{2y}\}}{(0,0,-1)}{0}{0}{(0,0,0)}{(0,0,0)}
}
\MOOJointClass{2}{c}{\(G_{c}=\bigl\{\)\(\{E\mathbin{\Vert} E\}\),\allowbreak{} \(\{E\mathbin{\Vert} I\}\),\allowbreak{} \(\{\Theta\mathbin{\Vert} C_{2y}\}\),\allowbreak{} \(\{\Theta\mathbin{\Vert} \sigma_{y}\}\),\allowbreak{} \(\{C_{2\perp}\Theta\mathbin{\Vert} C_{2z}\}\),\allowbreak{} \(\{C_{2\perp}\Theta\mathbin{\Vert} \sigma_{z}\}\),\allowbreak{} \(\{C_{2\perp}\mathbin{\Vert} C_{2x}\}\),\allowbreak{} \(\{C_{2\perp}\mathbin{\Vert} \sigma_{x}\}\)\(\bigr\}\)}{
  \MOOJointRow{\{E\mathbin{\Vert} E\}}{(0,1,0)}{0}{0}{(0,0,0)}{(M_{1},0,0)}
  \MOOJointRow{\{E\mathbin{\Vert} C_{2z}\}}{(0,-1,0)}{0}{0}{(0,0,0)}{(-M_{1},0,0)}
}
\MOOJointClass{4}{d}{\(G_{d}=\bigl\{\)\(\{E\mathbin{\Vert} E\}\),\allowbreak{} \(\{E\mathbin{\Vert} I\}\),\allowbreak{} \(\{C_{2\perp}\mathbin{\Vert} C_{2x}\}\),\allowbreak{} \(\{C_{2\perp}\mathbin{\Vert} \sigma_{x}\}\)\(\bigr\}\)}{
  \MOOJointRow{\{E\mathbin{\Vert} E\}}{(0,n_{y},n_{z})}{0}{0}{(0,0,0)}{(M_{1},0,0)}
  \MOOJointRow{\{E\mathbin{\Vert} C_{2z}\}}{(0,-n_{y},n_{z})}{0}{0}{(0,0,0)}{(-M_{1},0,0)}
  \MOOJointRow{\{\Theta\mathbin{\Vert} C_{2y}\}}{(0,n_{y},-n_{z})}{0}{0}{(0,0,0)}{(M_{1},0,0)}
  \MOOJointRow{\{\Theta\mathbin{\Vert} C_{2x}\}}{(0,-n_{y},-n_{z})}{0}{0}{(0,0,0)}{(-M_{1},0,0)}
}
\MOOJointClass{4}{e}{\(G_{e}=\bigl\{\)\(\{E\mathbin{\Vert} E\}\),\allowbreak{} \(\{E\mathbin{\Vert} I\}\),\allowbreak{} \(\{C_{2\perp}\Theta\mathbin{\Vert} C_{2z}\}\),\allowbreak{} \(\{C_{2\perp}\Theta\mathbin{\Vert} \sigma_{z}\}\)\(\bigr\}\)}{
  \MOOJointRow{\{E\mathbin{\Vert} E\}}{(n_{x},n_{y},0)}{0}{0}{(0,0,0)}{(M_{2},M_{1},0)}
  \MOOJointRow{\{E\mathbin{\Vert} C_{2z}\}}{(-n_{x},-n_{y},0)}{0}{0}{(0,0,0)}{(-M_{2},-M_{1},0)}
  \MOOJointRow{\{\Theta\mathbin{\Vert} C_{2y}\}}{(-n_{x},n_{y},0)}{0}{0}{(0,0,0)}{(M_{2},-M_{1},0)}
  \MOOJointRow{\{\Theta\mathbin{\Vert} C_{2x}\}}{(n_{x},-n_{y},0)}{0}{0}{(0,0,0)}{(-M_{2},M_{1},0)}
}
\MOOJointClass{4}{f}{\(G_{f}=\bigl\{\)\(\{E\mathbin{\Vert} E\}\),\allowbreak{} \(\{E\mathbin{\Vert} I\}\),\allowbreak{} \(\{C_{2\perp}\mathbin{\Vert} C_{2y}\}\),\allowbreak{} \(\{C_{2\perp}\mathbin{\Vert} \sigma_{y}\}\)\(\bigr\}\)}{
  \MOOJointRow{\{E\mathbin{\Vert} E\}}{(n_{x},0,n_{z})}{0}{0}{(0,0,0)}{(0,M_{1},0)}
  \MOOJointRow{\{E\mathbin{\Vert} C_{2z}\}}{(-n_{x},0,n_{z})}{0}{0}{(0,0,0)}{(0,-M_{1},0)}
  \MOOJointRow{\{\Theta\mathbin{\Vert} C_{2y}\}}{(-n_{x},0,-n_{z})}{0}{0}{(0,0,0)}{(0,-M_{1},0)}
  \MOOJointRow{\{\Theta\mathbin{\Vert} C_{2x}\}}{(n_{x},0,-n_{z})}{0}{0}{(0,0,0)}{(0,M_{1},0)}
}
\MOOJointClass{8}{g}{\(G_{g}=\bigl\{\)\(\{E\mathbin{\Vert} E\}\),\allowbreak{} \(\{E\mathbin{\Vert} I\}\)\(\bigr\}\)}{
  \MOOJointRow{\{E\mathbin{\Vert} E\}}{(n_{x},n_{y},n_{z})}{0}{0}{(0,0,0)}{(M_{3},M_{2},M_{1})}
  \MOOJointRow{\{E\mathbin{\Vert} C_{2z}\}}{(-n_{x},-n_{y},n_{z})}{0}{0}{(0,0,0)}{(-M_{3},-M_{2},M_{1})}
  \MOOJointRow{\{\Theta\mathbin{\Vert} C_{2y}\}}{(-n_{x},n_{y},-n_{z})}{0}{0}{(0,0,0)}{(M_{3},-M_{2},M_{1})}
  \MOOJointRow{\{\Theta\mathbin{\Vert} C_{2x}\}}{(n_{x},-n_{y},-n_{z})}{0}{0}{(0,0,0)}{(-M_{3},M_{2},M_{1})}
  \MOOJointRow{\{C_{2\perp}\Theta\mathbin{\Vert} E\}}{(-n_{x},-n_{y},-n_{z})}{0}{0}{(0,0,0)}{(-M_{3},-M_{2},-M_{1})}
  \MOOJointRow{\{C_{2\perp}\Theta\mathbin{\Vert} C_{2z}\}}{(n_{x},n_{y},-n_{z})}{0}{0}{(0,0,0)}{(M_{3},M_{2},-M_{1})}
  \MOOJointRow{\{C_{2\perp}\mathbin{\Vert} C_{2y}\}}{(n_{x},-n_{y},n_{z})}{0}{0}{(0,0,0)}{(-M_{3},M_{2},-M_{1})}
  \MOOJointRow{\{C_{2\perp}\mathbin{\Vert} C_{2x}\}}{(-n_{x},n_{y},n_{z})}{0}{0}{(0,0,0)}{(M_{3},-M_{2},-M_{1})}
}
\MOOJointEndTable

\MOOJointTable{Wyckoff MOOs and tensorial forms for \mbox{\texttt{47.2.1.1.L}}, \mbox{\texttt{47.2.1.2.L}}, \mbox{\texttt{47.2.1.3.L}}, \mbox{\texttt{47.2.1.4.L}}, \mbox{\texttt{47.2.1.5.L}}, \mbox{\texttt{47.2.1.6.L}}, \mbox{\texttt{48.2.1.1.L}}, \mbox{\texttt{49.2.1.1.L}}, \mbox{\texttt{49.2.1.2.L}}, \mbox{\texttt{49.2.1.3.L}}, \mbox{\texttt{49.2.1.4.L}}, \mbox{\texttt{49.2.1.5.L}}, \mbox{\texttt{49.2.1.6.L}}, \mbox{\texttt{50.2.1.1.L}}, \mbox{\texttt{50.2.1.2.L}}, \mbox{\texttt{50.2.1.3.L}}, \mbox{\texttt{51.2.1.1.L}}, \mbox{\texttt{51.2.1.2.L}}, \mbox{\texttt{51.2.1.3.L}}, \mbox{\texttt{51.2.1.4.L}}, \mbox{\texttt{51.2.1.5.L}}, \mbox{\texttt{51.2.1.6.L}}, \mbox{\texttt{51.2.1.7.L}}, \mbox{\texttt{51.2.1.8.L}}, \mbox{\texttt{51.2.1.9.L}}, \mbox{\texttt{51.2.1.10.L}}, \mbox{\texttt{53.2.1.1.L}}, \mbox{\texttt{53.2.1.2.L}}, \mbox{\texttt{53.2.1.3.L}}, \mbox{\texttt{53.2.1.4.L}}, \mbox{\texttt{54.2.1.1.L}}, \mbox{\texttt{54.2.1.2.L}}, \mbox{\texttt{54.2.1.3.L}}, \mbox{\texttt{54.2.1.4.L}}, \mbox{\texttt{55.2.1.1.L}}, \mbox{\texttt{55.2.1.2.L}}, \mbox{\texttt{55.2.1.3.L}}, \mbox{\texttt{57.2.1.1.L}}, \mbox{\texttt{57.2.1.2.L}}, \mbox{\texttt{57.2.1.3.L}}, \mbox{\texttt{57.2.1.4.L}}, \mbox{\texttt{59.2.1.1.L}}, \mbox{\texttt{59.2.1.2.L}}, \mbox{\texttt{59.2.1.3.L}}, \mbox{\texttt{63.2.1.1.L}}, \mbox{\texttt{63.2.1.2.L}}, \mbox{\texttt{63.2.1.3.L}}, \mbox{\texttt{63.2.1.4.L}}, \mbox{\texttt{63.2.1.5.L}}, \mbox{\texttt{63.2.1.6.L}}, \mbox{\texttt{63.2.1.7.L}}, \mbox{\texttt{63.2.1.8.L}}, \mbox{\texttt{64.2.1.1.L}}, \mbox{\texttt{64.2.1.2.L}}, \mbox{\texttt{64.2.1.3.L}}, \mbox{\texttt{64.2.1.4.L}}, \mbox{\texttt{64.2.1.5.L}}, \mbox{\texttt{64.2.1.6.L}}, \mbox{\texttt{64.2.1.7.L}}, \mbox{\texttt{64.2.1.8.L}}, \mbox{\texttt{65.2.1.1.L}}, \mbox{\texttt{65.2.1.2.L}}, \mbox{\texttt{65.2.1.3.L}}, \mbox{\texttt{65.2.1.4.L}}, \mbox{\texttt{65.2.1.5.L}}, \mbox{\texttt{65.2.1.6.L}}, \mbox{\texttt{65.2.1.7.L}}, \mbox{\texttt{65.2.1.8.L}}, \mbox{\texttt{65.2.1.9.L}}, \mbox{\texttt{65.2.1.10.L}}, \mbox{\texttt{65.2.1.11.L}}, \mbox{\texttt{65.2.1.12.L}}, \mbox{\texttt{66.2.1.1.L}}, \mbox{\texttt{66.2.1.2.L}}, \mbox{\texttt{66.2.1.3.L}}, \mbox{\texttt{66.2.1.4.L}}, \mbox{\texttt{66.2.1.5.L}}, \mbox{\texttt{66.2.1.6.L}}, \mbox{\texttt{67.2.1.1.L}}, \mbox{\texttt{67.2.1.2.L}}, \mbox{\texttt{67.2.1.3.L}}, \mbox{\texttt{67.2.1.4.L}}, \mbox{\texttt{67.2.1.5.L}}, \mbox{\texttt{67.2.1.6.L}}, \mbox{\texttt{67.2.1.7.L}}, \mbox{\texttt{67.2.1.8.L}}, \mbox{\texttt{67.2.1.9.L}}, \mbox{\texttt{67.2.1.10.L}}, \mbox{\texttt{68.2.1.1.L}}, \mbox{\texttt{68.2.1.2.L}}, \mbox{\texttt{68.2.1.3.L}}, \mbox{\texttt{68.2.1.4.L}}, \mbox{\texttt{69.2.1.1.L}}, \mbox{\texttt{69.2.1.2.L}}, \mbox{\texttt{69.2.1.3.L}}, \mbox{\texttt{69.2.1.4.L}}, \mbox{\texttt{69.2.1.5.L}}, \mbox{\texttt{69.2.1.6.L}}, \mbox{\texttt{71.2.1.1.L}}, \mbox{\texttt{71.2.1.2.L}}, \mbox{\texttt{71.2.1.3.L}}, \mbox{\texttt{71.2.1.4.L}}, \mbox{\texttt{72.2.1.1.L}}, \mbox{\texttt{72.2.1.2.L}}, \mbox{\texttt{72.2.1.3.L}}, \mbox{\texttt{72.2.1.4.L}}, \mbox{\texttt{72.2.1.5.L}}, \mbox{\texttt{72.2.1.6.L}}, \mbox{\texttt{73.2.1.1.L}}, \mbox{\texttt{73.2.1.2.L}}, \mbox{\texttt{74.2.1.1.L}}, \mbox{\texttt{74.2.1.2.L}}, \mbox{\texttt{74.2.1.3.L}}, \mbox{\texttt{74.2.1.4.L}}}{tab:magnetic-orientation-031,tab:moo-responses-031}
\MOOJointClass{2}{a}{\(G_{a}=\bigl\{\)\(\{E\mathbin{\Vert} E\}\),\allowbreak{} \(\{E\mathbin{\Vert} C_{2x}\}\),\allowbreak{} \(\{E\mathbin{\Vert} I\}\),\allowbreak{} \(\{E\mathbin{\Vert} \sigma_{x}\}\),\allowbreak{} \(\{\Theta\mathbin{\Vert} E\}\),\allowbreak{} \(\{\Theta\mathbin{\Vert} C_{2x}\}\),\allowbreak{} \(\{\Theta\mathbin{\Vert} I\}\),\allowbreak{} \(\{\Theta\mathbin{\Vert} \sigma_{x}\}\),\allowbreak{} \(\{C_{2\perp}\Theta\mathbin{\Vert} C_{2z}\}\),\allowbreak{} \(\{C_{2\perp}\Theta\mathbin{\Vert} C_{2y}\}\),\allowbreak{} \(\{C_{2\perp}\Theta\mathbin{\Vert} \sigma_{z}\}\),\allowbreak{} \(\{C_{2\perp}\Theta\mathbin{\Vert} \sigma_{y}\}\),\allowbreak{} \(\{C_{2\perp}\mathbin{\Vert} C_{2z}\}\),\allowbreak{} \(\{C_{2\perp}\mathbin{\Vert} C_{2y}\}\),\allowbreak{} \(\{C_{2\perp}\mathbin{\Vert} \sigma_{z}\}\),\allowbreak{} \(\{C_{2\perp}\mathbin{\Vert} \sigma_{y}\}\)\(\bigr\}\)}{
  \MOOJointRow{\{E\mathbin{\Vert} E\}}{(1,0,0)}{0}{0}{(0,0,0)}{(0,0,0)}
  \MOOJointRow{\{E\mathbin{\Vert} C_{2z}\}}{(-1,0,0)}{0}{0}{(0,0,0)}{(0,0,0)}
}
\MOOJointClass{2}{b}{\(G_{b}=\bigl\{\)\(\{E\mathbin{\Vert} E\}\),\allowbreak{} \(\{E\mathbin{\Vert} C_{2z}\}\),\allowbreak{} \(\{E\mathbin{\Vert} I\}\),\allowbreak{} \(\{E\mathbin{\Vert} \sigma_{z}\}\),\allowbreak{} \(\{\Theta\mathbin{\Vert} E\}\),\allowbreak{} \(\{\Theta\mathbin{\Vert} C_{2z}\}\),\allowbreak{} \(\{\Theta\mathbin{\Vert} I\}\),\allowbreak{} \(\{\Theta\mathbin{\Vert} \sigma_{z}\}\),\allowbreak{} \(\{C_{2\perp}\Theta\mathbin{\Vert} C_{2y}\}\),\allowbreak{} \(\{C_{2\perp}\Theta\mathbin{\Vert} C_{2x}\}\),\allowbreak{} \(\{C_{2\perp}\Theta\mathbin{\Vert} \sigma_{y}\}\),\allowbreak{} \(\{C_{2\perp}\Theta\mathbin{\Vert} \sigma_{x}\}\),\allowbreak{} \(\{C_{2\perp}\mathbin{\Vert} C_{2y}\}\),\allowbreak{} \(\{C_{2\perp}\mathbin{\Vert} C_{2x}\}\),\allowbreak{} \(\{C_{2\perp}\mathbin{\Vert} \sigma_{y}\}\),\allowbreak{} \(\{C_{2\perp}\mathbin{\Vert} \sigma_{x}\}\)\(\bigr\}\)}{
  \MOOJointRow{\{E\mathbin{\Vert} E\}}{(0,0,1)}{0}{0}{(0,0,0)}{(0,0,0)}
  \MOOJointRow{\{E\mathbin{\Vert} C_{2y}\}}{(0,0,-1)}{0}{0}{(0,0,0)}{(0,0,0)}
}
\MOOJointClass{2}{c}{\(G_{c}=\bigl\{\)\(\{E\mathbin{\Vert} E\}\),\allowbreak{} \(\{E\mathbin{\Vert} C_{2y}\}\),\allowbreak{} \(\{E\mathbin{\Vert} I\}\),\allowbreak{} \(\{E\mathbin{\Vert} \sigma_{y}\}\),\allowbreak{} \(\{\Theta\mathbin{\Vert} E\}\),\allowbreak{} \(\{\Theta\mathbin{\Vert} C_{2y}\}\),\allowbreak{} \(\{\Theta\mathbin{\Vert} I\}\),\allowbreak{} \(\{\Theta\mathbin{\Vert} \sigma_{y}\}\),\allowbreak{} \(\{C_{2\perp}\Theta\mathbin{\Vert} C_{2z}\}\),\allowbreak{} \(\{C_{2\perp}\Theta\mathbin{\Vert} C_{2x}\}\),\allowbreak{} \(\{C_{2\perp}\Theta\mathbin{\Vert} \sigma_{z}\}\),\allowbreak{} \(\{C_{2\perp}\Theta\mathbin{\Vert} \sigma_{x}\}\),\allowbreak{} \(\{C_{2\perp}\mathbin{\Vert} C_{2z}\}\),\allowbreak{} \(\{C_{2\perp}\mathbin{\Vert} C_{2x}\}\),\allowbreak{} \(\{C_{2\perp}\mathbin{\Vert} \sigma_{z}\}\),\allowbreak{} \(\{C_{2\perp}\mathbin{\Vert} \sigma_{x}\}\)\(\bigr\}\)}{
  \MOOJointRow{\{E\mathbin{\Vert} E\}}{(0,1,0)}{0}{0}{(0,0,0)}{(0,0,0)}
  \MOOJointRow{\{E\mathbin{\Vert} C_{2z}\}}{(0,-1,0)}{0}{0}{(0,0,0)}{(0,0,0)}
}
\MOOJointClass{4}{d}{\(G_{d}=\bigl\{\)\(\{E\mathbin{\Vert} E\}\),\allowbreak{} \(\{E\mathbin{\Vert} I\}\),\allowbreak{} \(\{\Theta\mathbin{\Vert} E\}\),\allowbreak{} \(\{\Theta\mathbin{\Vert} I\}\),\allowbreak{} \(\{C_{2\perp}\Theta\mathbin{\Vert} C_{2x}\}\),\allowbreak{} \(\{C_{2\perp}\Theta\mathbin{\Vert} \sigma_{x}\}\),\allowbreak{} \(\{C_{2\perp}\mathbin{\Vert} C_{2x}\}\),\allowbreak{} \(\{C_{2\perp}\mathbin{\Vert} \sigma_{x}\}\)\(\bigr\}\)}{
  \MOOJointRow{\{E\mathbin{\Vert} E\}}{(0,n_{y},n_{z})}{0}{0}{(0,0,0)}{(0,0,0)}
  \MOOJointRow{\{E\mathbin{\Vert} C_{2z}\}}{(0,-n_{y},n_{z})}{0}{0}{(0,0,0)}{(0,0,0)}
  \MOOJointRow{\{E\mathbin{\Vert} C_{2y}\}}{(0,n_{y},-n_{z})}{0}{0}{(0,0,0)}{(0,0,0)}
  \MOOJointRow{\{E\mathbin{\Vert} C_{2x}\}}{(0,-n_{y},-n_{z})}{0}{0}{(0,0,0)}{(0,0,0)}
}
\MOOJointClass{4}{e}{\(G_{e}=\bigl\{\)\(\{E\mathbin{\Vert} E\}\),\allowbreak{} \(\{E\mathbin{\Vert} I\}\),\allowbreak{} \(\{\Theta\mathbin{\Vert} E\}\),\allowbreak{} \(\{\Theta\mathbin{\Vert} I\}\),\allowbreak{} \(\{C_{2\perp}\Theta\mathbin{\Vert} C_{2z}\}\),\allowbreak{} \(\{C_{2\perp}\Theta\mathbin{\Vert} \sigma_{z}\}\),\allowbreak{} \(\{C_{2\perp}\mathbin{\Vert} C_{2z}\}\),\allowbreak{} \(\{C_{2\perp}\mathbin{\Vert} \sigma_{z}\}\)\(\bigr\}\)}{
  \MOOJointRow{\{E\mathbin{\Vert} E\}}{(n_{x},n_{y},0)}{0}{0}{(0,0,0)}{(0,0,0)}
  \MOOJointRow{\{E\mathbin{\Vert} C_{2z}\}}{(-n_{x},-n_{y},0)}{0}{0}{(0,0,0)}{(0,0,0)}
  \MOOJointRow{\{E\mathbin{\Vert} C_{2y}\}}{(-n_{x},n_{y},0)}{0}{0}{(0,0,0)}{(0,0,0)}
  \MOOJointRow{\{E\mathbin{\Vert} C_{2x}\}}{(n_{x},-n_{y},0)}{0}{0}{(0,0,0)}{(0,0,0)}
}
\MOOJointClass{4}{f}{\(G_{f}=\bigl\{\)\(\{E\mathbin{\Vert} E\}\),\allowbreak{} \(\{E\mathbin{\Vert} I\}\),\allowbreak{} \(\{\Theta\mathbin{\Vert} E\}\),\allowbreak{} \(\{\Theta\mathbin{\Vert} I\}\),\allowbreak{} \(\{C_{2\perp}\Theta\mathbin{\Vert} C_{2y}\}\),\allowbreak{} \(\{C_{2\perp}\Theta\mathbin{\Vert} \sigma_{y}\}\),\allowbreak{} \(\{C_{2\perp}\mathbin{\Vert} C_{2y}\}\),\allowbreak{} \(\{C_{2\perp}\mathbin{\Vert} \sigma_{y}\}\)\(\bigr\}\)}{
  \MOOJointRow{\{E\mathbin{\Vert} E\}}{(n_{x},0,n_{z})}{0}{0}{(0,0,0)}{(0,0,0)}
  \MOOJointRow{\{E\mathbin{\Vert} C_{2z}\}}{(-n_{x},0,n_{z})}{0}{0}{(0,0,0)}{(0,0,0)}
  \MOOJointRow{\{E\mathbin{\Vert} C_{2y}\}}{(-n_{x},0,-n_{z})}{0}{0}{(0,0,0)}{(0,0,0)}
  \MOOJointRow{\{E\mathbin{\Vert} C_{2x}\}}{(n_{x},0,-n_{z})}{0}{0}{(0,0,0)}{(0,0,0)}
}
\MOOJointClass{8}{g}{\(G_{g}=\bigl\{\)\(\{E\mathbin{\Vert} E\}\),\allowbreak{} \(\{E\mathbin{\Vert} I\}\),\allowbreak{} \(\{\Theta\mathbin{\Vert} E\}\),\allowbreak{} \(\{\Theta\mathbin{\Vert} I\}\)\(\bigr\}\)}{
  \MOOJointRow{\{E\mathbin{\Vert} E\}}{(n_{x},n_{y},n_{z})}{0}{0}{(0,0,0)}{(0,0,0)}
  \MOOJointRow{\{E\mathbin{\Vert} C_{2z}\}}{(-n_{x},-n_{y},n_{z})}{0}{0}{(0,0,0)}{(0,0,0)}
  \MOOJointRow{\{E\mathbin{\Vert} C_{2y}\}}{(-n_{x},n_{y},-n_{z})}{0}{0}{(0,0,0)}{(0,0,0)}
  \MOOJointRow{\{E\mathbin{\Vert} C_{2x}\}}{(n_{x},-n_{y},-n_{z})}{0}{0}{(0,0,0)}{(0,0,0)}
  \MOOJointRow{\{C_{2\perp}\Theta\mathbin{\Vert} E\}}{(-n_{x},-n_{y},-n_{z})}{0}{0}{(0,0,0)}{(0,0,0)}
  \MOOJointRow{\{C_{2\perp}\Theta\mathbin{\Vert} C_{2z}\}}{(n_{x},n_{y},-n_{z})}{0}{0}{(0,0,0)}{(0,0,0)}
  \MOOJointRow{\{C_{2\perp}\Theta\mathbin{\Vert} C_{2y}\}}{(n_{x},-n_{y},n_{z})}{0}{0}{(0,0,0)}{(0,0,0)}
  \MOOJointRow{\{C_{2\perp}\Theta\mathbin{\Vert} C_{2x}\}}{(-n_{x},n_{y},n_{z})}{0}{0}{(0,0,0)}{(0,0,0)}
}
\MOOJointEndTable

\MOOJointTable{Wyckoff MOOs and tensorial forms for \mbox{\texttt{48.1.2.3.L}}, \mbox{\texttt{51.1.2.7.L}}, \mbox{\texttt{52.1.2.5.L}}, \mbox{\texttt{53.1.2.6.L}}, \mbox{\texttt{54.1.2.7.L}}, \mbox{\texttt{56.1.2.4.L}}, \mbox{\texttt{57.1.2.5.L}}, \mbox{\texttt{59.1.2.5.L}}, \mbox{\texttt{60.1.2.7.L}}, \mbox{\texttt{62.1.2.7.L}}, \mbox{\texttt{63.1.2.5.L}}, \mbox{\texttt{64.1.2.5.L}}, \mbox{\texttt{65.1.2.4.L}}, \mbox{\texttt{68.1.2.4.L}}, \mbox{\texttt{70.1.2.3.L}}, \mbox{\texttt{71.1.2.3.L}}, \mbox{\texttt{73.1.2.3.L}}, \mbox{\texttt{74.1.2.5.L}}}{tab:magnetic-orientation-032,tab:moo-responses-032}
\MOOJointClass{2}{a}{\(G_{a}=\bigl\{\)\(\{E\mathbin{\Vert} E\}\),\allowbreak{} \(\{E\mathbin{\Vert} I\}\),\allowbreak{} \(\{\Theta\mathbin{\Vert} C_{2x}\}\),\allowbreak{} \(\{\Theta\mathbin{\Vert} \sigma_{x}\}\),\allowbreak{} \(\{C_{2\perp}\Theta\mathbin{\Vert} C_{2y}\}\),\allowbreak{} \(\{C_{2\perp}\Theta\mathbin{\Vert} \sigma_{y}\}\),\allowbreak{} \(\{C_{2\perp}\mathbin{\Vert} C_{2z}\}\),\allowbreak{} \(\{C_{2\perp}\mathbin{\Vert} \sigma_{z}\}\)\(\bigr\}\)}{
  \MOOJointRow{\{E\mathbin{\Vert} E\}}{(1,0,0)}{0}{0}{(0,0,0)}{(0,0,M_{1})}
  \MOOJointRow{\{E\mathbin{\Vert} C_{2y}\}}{(-1,0,0)}{0}{0}{(0,0,0)}{(0,0,-M_{1})}
}
\MOOJointClass{2}{b}{\(G_{b}=\bigl\{\)\(\{E\mathbin{\Vert} E\}\),\allowbreak{} \(\{E\mathbin{\Vert} C_{2y}\}\),\allowbreak{} \(\{E\mathbin{\Vert} I\}\),\allowbreak{} \(\{E\mathbin{\Vert} \sigma_{y}\}\),\allowbreak{} \(\{C_{2\perp}\mathbin{\Vert} C_{2z}\}\),\allowbreak{} \(\{C_{2\perp}\mathbin{\Vert} C_{2x}\}\),\allowbreak{} \(\{C_{2\perp}\mathbin{\Vert} \sigma_{z}\}\),\allowbreak{} \(\{C_{2\perp}\mathbin{\Vert} \sigma_{x}\}\)\(\bigr\}\)}{
  \MOOJointRow{\{E\mathbin{\Vert} E\}}{(0,1,0)}{0}{0}{(0,0,0)}{(0,0,0)}
  \MOOJointRow{\{\Theta\mathbin{\Vert} C_{2z}\}}{(0,-1,0)}{0}{0}{(0,0,0)}{(0,0,0)}
}
\MOOJointClass{2}{c}{\(G_{c}=\bigl\{\)\(\{E\mathbin{\Vert} E\}\),\allowbreak{} \(\{E\mathbin{\Vert} I\}\),\allowbreak{} \(\{\Theta\mathbin{\Vert} C_{2z}\}\),\allowbreak{} \(\{\Theta\mathbin{\Vert} \sigma_{z}\}\),\allowbreak{} \(\{C_{2\perp}\Theta\mathbin{\Vert} C_{2y}\}\),\allowbreak{} \(\{C_{2\perp}\Theta\mathbin{\Vert} \sigma_{y}\}\),\allowbreak{} \(\{C_{2\perp}\mathbin{\Vert} C_{2x}\}\),\allowbreak{} \(\{C_{2\perp}\mathbin{\Vert} \sigma_{x}\}\)\(\bigr\}\)}{
  \MOOJointRow{\{E\mathbin{\Vert} E\}}{(0,0,1)}{0}{0}{(0,0,0)}{(M_{1},0,0)}
  \MOOJointRow{\{E\mathbin{\Vert} C_{2y}\}}{(0,0,-1)}{0}{0}{(0,0,0)}{(-M_{1},0,0)}
}
\MOOJointClass{4}{d}{\(G_{d}=\bigl\{\)\(\{E\mathbin{\Vert} E\}\),\allowbreak{} \(\{E\mathbin{\Vert} I\}\),\allowbreak{} \(\{C_{2\perp}\mathbin{\Vert} C_{2x}\}\),\allowbreak{} \(\{C_{2\perp}\mathbin{\Vert} \sigma_{x}\}\)\(\bigr\}\)}{
  \MOOJointRow{\{E\mathbin{\Vert} E\}}{(0,n_{y},n_{z})}{0}{0}{(0,0,0)}{(M_{1},0,0)}
  \MOOJointRow{\{E\mathbin{\Vert} C_{2y}\}}{(0,n_{y},-n_{z})}{0}{0}{(0,0,0)}{(-M_{1},0,0)}
  \MOOJointRow{\{\Theta\mathbin{\Vert} C_{2z}\}}{(0,-n_{y},n_{z})}{0}{0}{(0,0,0)}{(M_{1},0,0)}
  \MOOJointRow{\{\Theta\mathbin{\Vert} C_{2x}\}}{(0,-n_{y},-n_{z})}{0}{0}{(0,0,0)}{(-M_{1},0,0)}
}
\MOOJointClass{4}{e}{\(G_{e}=\bigl\{\)\(\{E\mathbin{\Vert} E\}\),\allowbreak{} \(\{E\mathbin{\Vert} I\}\),\allowbreak{} \(\{C_{2\perp}\Theta\mathbin{\Vert} C_{2y}\}\),\allowbreak{} \(\{C_{2\perp}\Theta\mathbin{\Vert} \sigma_{y}\}\)\(\bigr\}\)}{
  \MOOJointRow{\{E\mathbin{\Vert} E\}}{(n_{x},0,n_{z})}{0}{0}{(0,0,0)}{(M_{2},0,M_{1})}
  \MOOJointRow{\{E\mathbin{\Vert} C_{2y}\}}{(-n_{x},0,-n_{z})}{0}{0}{(0,0,0)}{(-M_{2},0,-M_{1})}
  \MOOJointRow{\{\Theta\mathbin{\Vert} C_{2z}\}}{(-n_{x},0,n_{z})}{0}{0}{(0,0,0)}{(M_{2},0,-M_{1})}
  \MOOJointRow{\{\Theta\mathbin{\Vert} C_{2x}\}}{(n_{x},0,-n_{z})}{0}{0}{(0,0,0)}{(-M_{2},0,M_{1})}
}
\MOOJointClass{4}{f}{\(G_{f}=\bigl\{\)\(\{E\mathbin{\Vert} E\}\),\allowbreak{} \(\{E\mathbin{\Vert} I\}\),\allowbreak{} \(\{C_{2\perp}\mathbin{\Vert} C_{2z}\}\),\allowbreak{} \(\{C_{2\perp}\mathbin{\Vert} \sigma_{z}\}\)\(\bigr\}\)}{
  \MOOJointRow{\{E\mathbin{\Vert} E\}}{(n_{x},n_{y},0)}{0}{0}{(0,0,0)}{(0,0,M_{1})}
  \MOOJointRow{\{E\mathbin{\Vert} C_{2y}\}}{(-n_{x},n_{y},0)}{0}{0}{(0,0,0)}{(0,0,-M_{1})}
  \MOOJointRow{\{\Theta\mathbin{\Vert} C_{2z}\}}{(-n_{x},-n_{y},0)}{0}{0}{(0,0,0)}{(0,0,-M_{1})}
  \MOOJointRow{\{\Theta\mathbin{\Vert} C_{2x}\}}{(n_{x},-n_{y},0)}{0}{0}{(0,0,0)}{(0,0,M_{1})}
}
\MOOJointClass{8}{g}{\(G_{g}=\bigl\{\)\(\{E\mathbin{\Vert} E\}\),\allowbreak{} \(\{E\mathbin{\Vert} I\}\)\(\bigr\}\)}{
  \MOOJointRow{\{E\mathbin{\Vert} E\}}{(n_{x},n_{y},n_{z})}{0}{0}{(0,0,0)}{(M_{3},M_{2},M_{1})}
  \MOOJointRow{\{E\mathbin{\Vert} C_{2y}\}}{(-n_{x},n_{y},-n_{z})}{0}{0}{(0,0,0)}{(-M_{3},M_{2},-M_{1})}
  \MOOJointRow{\{\Theta\mathbin{\Vert} C_{2z}\}}{(-n_{x},-n_{y},n_{z})}{0}{0}{(0,0,0)}{(M_{3},M_{2},-M_{1})}
  \MOOJointRow{\{\Theta\mathbin{\Vert} C_{2x}\}}{(n_{x},-n_{y},-n_{z})}{0}{0}{(0,0,0)}{(-M_{3},M_{2},M_{1})}
  \MOOJointRow{\{C_{2\perp}\Theta\mathbin{\Vert} E\}}{(-n_{x},-n_{y},-n_{z})}{0}{0}{(0,0,0)}{(-M_{3},-M_{2},-M_{1})}
  \MOOJointRow{\{C_{2\perp}\Theta\mathbin{\Vert} C_{2y}\}}{(n_{x},-n_{y},n_{z})}{0}{0}{(0,0,0)}{(M_{3},-M_{2},M_{1})}
  \MOOJointRow{\{C_{2\perp}\mathbin{\Vert} C_{2z}\}}{(n_{x},n_{y},-n_{z})}{0}{0}{(0,0,0)}{(-M_{3},-M_{2},M_{1})}
  \MOOJointRow{\{C_{2\perp}\mathbin{\Vert} C_{2x}\}}{(-n_{x},n_{y},n_{z})}{0}{0}{(0,0,0)}{(M_{3},-M_{2},-M_{1})}
}
\MOOJointEndTable

\MOOJointTable{Wyckoff MOOs and tensorial forms for \mbox{\texttt{49.1.2.1.L}}, \mbox{\texttt{51.1.2.2.L}}, \mbox{\texttt{52.1.2.3.L}}, \mbox{\texttt{53.1.2.2.L}}, \mbox{\texttt{54.1.2.2.L}}, \mbox{\texttt{55.1.2.2.L}}, \mbox{\texttt{57.1.2.2.L}}, \mbox{\texttt{58.1.2.2.L}}, \mbox{\texttt{59.1.2.1.L}}, \mbox{\texttt{60.1.2.1.L}}, \mbox{\texttt{62.1.2.3.L}}, \mbox{\texttt{63.1.2.1.L}}, \mbox{\texttt{64.1.2.1.L}}, \mbox{\texttt{65.1.2.1.L}}}{tab:magnetic-orientation-033,tab:magnetic-orientation-037,tab:moo-responses-033,tab:moo-responses-037}
\MOOJointClass{2}{a}{\(G_{a}=\bigl\{\)\(\{E\mathbin{\Vert} E\}\),\allowbreak{} \(\{E\mathbin{\Vert} \sigma_{z}\}\),\allowbreak{} \(\{\Theta\mathbin{\Vert} C_{2z}\}\),\allowbreak{} \(\{\Theta\mathbin{\Vert} I\}\),\allowbreak{} \(\{C_{2\perp}\Theta\mathbin{\Vert} C_{2x}\}\),\allowbreak{} \(\{C_{2\perp}\Theta\mathbin{\Vert} \sigma_{y}\}\),\allowbreak{} \(\{C_{2\perp}\mathbin{\Vert} C_{2y}\}\),\allowbreak{} \(\{C_{2\perp}\mathbin{\Vert} \sigma_{x}\}\)\(\bigr\}\)}{
  \MOOJointRow{\{E\mathbin{\Vert} E\}}{(0,0,1)}{0}{0}{(0,0,0)}{(0,0,0)}
  \MOOJointRow{\{E\mathbin{\Vert} C_{2x}\}}{(0,0,-1)}{0}{0}{(0,0,0)}{(0,0,0)}
}
\MOOJointClass{2}{b}{\(G_{b}=\bigl\{\)\(\{E\mathbin{\Vert} E\}\),\allowbreak{} \(\{E\mathbin{\Vert} C_{2x}\}\),\allowbreak{} \(\{\Theta\mathbin{\Vert} \sigma_{x}\}\),\allowbreak{} \(\{\Theta\mathbin{\Vert} I\}\),\allowbreak{} \(\{C_{2\perp}\Theta\mathbin{\Vert} \sigma_{y}\}\),\allowbreak{} \(\{C_{2\perp}\Theta\mathbin{\Vert} \sigma_{z}\}\),\allowbreak{} \(\{C_{2\perp}\mathbin{\Vert} C_{2z}\}\),\allowbreak{} \(\{C_{2\perp}\mathbin{\Vert} C_{2y}\}\)\(\bigr\}\)}{
  \MOOJointRow{\{E\mathbin{\Vert} E\}}{(1,0,0)}{0}{B}{(0,0,0)}{(0,0,0)}
  \MOOJointRow{\{E\mathbin{\Vert} \sigma_{y}\}}{(-1,0,0)}{0}{-B}{(0,0,0)}{(0,0,0)}
}
\MOOJointClass{2}{c}{\(G_{c}=\bigl\{\)\(\{E\mathbin{\Vert} E\}\),\allowbreak{} \(\{E\mathbin{\Vert} \sigma_{y}\}\),\allowbreak{} \(\{\Theta\mathbin{\Vert} C_{2y}\}\),\allowbreak{} \(\{\Theta\mathbin{\Vert} I\}\),\allowbreak{} \(\{C_{2\perp}\Theta\mathbin{\Vert} C_{2x}\}\),\allowbreak{} \(\{C_{2\perp}\Theta\mathbin{\Vert} \sigma_{z}\}\),\allowbreak{} \(\{C_{2\perp}\mathbin{\Vert} C_{2z}\}\),\allowbreak{} \(\{C_{2\perp}\mathbin{\Vert} \sigma_{x}\}\)\(\bigr\}\)}{
  \MOOJointRow{\{E\mathbin{\Vert} E\}}{(0,1,0)}{0}{0}{(0,0,0)}{(0,0,0)}
  \MOOJointRow{\{E\mathbin{\Vert} C_{2x}\}}{(0,-1,0)}{0}{0}{(0,0,0)}{(0,0,0)}
}
\MOOJointClass{4}{d}{\(G_{d}=\bigl\{\)\(\{E\mathbin{\Vert} E\}\),\allowbreak{} \(\{\Theta\mathbin{\Vert} I\}\),\allowbreak{} \(\{C_{2\perp}\Theta\mathbin{\Vert} \sigma_{z}\}\),\allowbreak{} \(\{C_{2\perp}\mathbin{\Vert} C_{2z}\}\)\(\bigr\}\)}{
  \MOOJointRow{\{E\mathbin{\Vert} E\}}{(n_{x},n_{y},0)}{0}{B}{(0,0,0)}{(0,0,0)}
  \MOOJointRow{\{E\mathbin{\Vert} C_{2x}\}}{(n_{x},-n_{y},0)}{0}{B}{(0,0,0)}{(0,0,0)}
  \MOOJointRow{\{E\mathbin{\Vert} \sigma_{y}\}}{(-n_{x},n_{y},0)}{0}{-B}{(0,0,0)}{(0,0,0)}
  \MOOJointRow{\{E\mathbin{\Vert} \sigma_{z}\}}{(-n_{x},-n_{y},0)}{0}{-B}{(0,0,0)}{(0,0,0)}
}
\MOOJointClass{4}{e}{\(G_{e}=\bigl\{\)\(\{E\mathbin{\Vert} E\}\),\allowbreak{} \(\{\Theta\mathbin{\Vert} I\}\),\allowbreak{} \(\{C_{2\perp}\Theta\mathbin{\Vert} C_{2x}\}\),\allowbreak{} \(\{C_{2\perp}\mathbin{\Vert} \sigma_{x}\}\)\(\bigr\}\)}{
  \MOOJointRow{\{E\mathbin{\Vert} E\}}{(0,n_{y},n_{z})}{0}{0}{(0,0,0)}{(0,0,0)}
  \MOOJointRow{\{E\mathbin{\Vert} C_{2x}\}}{(0,-n_{y},-n_{z})}{0}{0}{(0,0,0)}{(0,0,0)}
  \MOOJointRow{\{E\mathbin{\Vert} \sigma_{y}\}}{(0,n_{y},-n_{z})}{0}{0}{(0,0,0)}{(0,0,0)}
  \MOOJointRow{\{E\mathbin{\Vert} \sigma_{z}\}}{(0,-n_{y},n_{z})}{0}{0}{(0,0,0)}{(0,0,0)}
}
\MOOJointClass{4}{f}{\(G_{f}=\bigl\{\)\(\{E\mathbin{\Vert} E\}\),\allowbreak{} \(\{\Theta\mathbin{\Vert} I\}\),\allowbreak{} \(\{C_{2\perp}\Theta\mathbin{\Vert} \sigma_{y}\}\),\allowbreak{} \(\{C_{2\perp}\mathbin{\Vert} C_{2y}\}\)\(\bigr\}\)}{
  \MOOJointRow{\{E\mathbin{\Vert} E\}}{(n_{x},0,n_{z})}{0}{B}{(0,0,0)}{(0,0,0)}
  \MOOJointRow{\{E\mathbin{\Vert} C_{2x}\}}{(n_{x},0,-n_{z})}{0}{B}{(0,0,0)}{(0,0,0)}
  \MOOJointRow{\{E\mathbin{\Vert} \sigma_{y}\}}{(-n_{x},0,-n_{z})}{0}{-B}{(0,0,0)}{(0,0,0)}
  \MOOJointRow{\{E\mathbin{\Vert} \sigma_{z}\}}{(-n_{x},0,n_{z})}{0}{-B}{(0,0,0)}{(0,0,0)}
}
\MOOJointClass{8}{g}{\(G_{g}=\bigl\{\)\(\{E\mathbin{\Vert} E\}\),\allowbreak{} \(\{\Theta\mathbin{\Vert} I\}\)\(\bigr\}\)}{
  \MOOJointRow{\{E\mathbin{\Vert} E\}}{(n_{x},n_{y},n_{z})}{0}{B}{(0,0,0)}{(0,0,0)}
  \MOOJointRow{\{E\mathbin{\Vert} C_{2x}\}}{(n_{x},-n_{y},-n_{z})}{0}{B}{(0,0,0)}{(0,0,0)}
  \MOOJointRow{\{E\mathbin{\Vert} \sigma_{y}\}}{(-n_{x},n_{y},-n_{z})}{0}{-B}{(0,0,0)}{(0,0,0)}
  \MOOJointRow{\{E\mathbin{\Vert} \sigma_{z}\}}{(-n_{x},-n_{y},n_{z})}{0}{-B}{(0,0,0)}{(0,0,0)}
  \MOOJointRow{\{C_{2\perp}\Theta\mathbin{\Vert} E\}}{(-n_{x},-n_{y},-n_{z})}{0}{-B}{(0,0,0)}{(0,0,0)}
  \MOOJointRow{\{C_{2\perp}\Theta\mathbin{\Vert} C_{2x}\}}{(-n_{x},n_{y},n_{z})}{0}{-B}{(0,0,0)}{(0,0,0)}
  \MOOJointRow{\{C_{2\perp}\Theta\mathbin{\Vert} \sigma_{y}\}}{(n_{x},-n_{y},n_{z})}{0}{B}{(0,0,0)}{(0,0,0)}
  \MOOJointRow{\{C_{2\perp}\Theta\mathbin{\Vert} \sigma_{z}\}}{(n_{x},n_{y},-n_{z})}{0}{B}{(0,0,0)}{(0,0,0)}
}
\MOOJointEndTable

\MOOJointTable{Wyckoff MOOs and tensorial forms for \mbox{\texttt{49.1.2.2.L}}, \mbox{\texttt{50.1.2.1.L}}, \mbox{\texttt{51.1.2.3.L}}, \mbox{\texttt{52.1.2.1.L}}, \mbox{\texttt{53.1.2.1.L}}, \mbox{\texttt{54.1.2.3.L}}, \mbox{\texttt{55.1.2.1.L}}, \mbox{\texttt{56.1.2.2.L}}, \mbox{\texttt{57.1.2.1.L}}, \mbox{\texttt{58.1.2.1.L}}, \mbox{\texttt{59.1.2.2.L}}, \mbox{\texttt{60.1.2.3.L}}, \mbox{\texttt{62.1.2.2.L}}, \mbox{\texttt{63.1.2.3.L}}, \mbox{\texttt{64.1.2.3.L}}, \mbox{\texttt{65.1.2.2.L}}, \mbox{\texttt{66.1.2.2.L}}, \mbox{\texttt{67.1.2.2.L}}, \mbox{\texttt{68.1.2.2.L}}, \mbox{\texttt{71.1.2.1.L}}, \mbox{\texttt{72.1.2.2.L}}, \mbox{\texttt{73.1.2.1.L}}, \mbox{\texttt{74.1.2.2.L}}}{tab:magnetic-orientation-034,tab:magnetic-orientation-040,tab:moo-responses-034,tab:moo-responses-040}
\MOOJointClass{2}{a}{\(G_{a}=\bigl\{\)\(\{E\mathbin{\Vert} E\}\),\allowbreak{} \(\{E\mathbin{\Vert} \sigma_{x}\}\),\allowbreak{} \(\{\Theta\mathbin{\Vert} C_{2x}\}\),\allowbreak{} \(\{\Theta\mathbin{\Vert} I\}\),\allowbreak{} \(\{C_{2\perp}\Theta\mathbin{\Vert} C_{2z}\}\),\allowbreak{} \(\{C_{2\perp}\Theta\mathbin{\Vert} \sigma_{y}\}\),\allowbreak{} \(\{C_{2\perp}\mathbin{\Vert} C_{2y}\}\),\allowbreak{} \(\{C_{2\perp}\mathbin{\Vert} \sigma_{z}\}\)\(\bigr\}\)}{
  \MOOJointRow{\{E\mathbin{\Vert} E\}}{(1,0,0)}{0}{0}{(0,0,0)}{(0,0,0)}
  \MOOJointRow{\{E\mathbin{\Vert} C_{2z}\}}{(-1,0,0)}{0}{0}{(0,0,0)}{(0,0,0)}
}
\MOOJointClass{2}{b}{\(G_{b}=\bigl\{\)\(\{E\mathbin{\Vert} E\}\),\allowbreak{} \(\{E\mathbin{\Vert} C_{2z}\}\),\allowbreak{} \(\{\Theta\mathbin{\Vert} I\}\),\allowbreak{} \(\{\Theta\mathbin{\Vert} \sigma_{z}\}\),\allowbreak{} \(\{C_{2\perp}\Theta\mathbin{\Vert} \sigma_{y}\}\),\allowbreak{} \(\{C_{2\perp}\Theta\mathbin{\Vert} \sigma_{x}\}\),\allowbreak{} \(\{C_{2\perp}\mathbin{\Vert} C_{2y}\}\),\allowbreak{} \(\{C_{2\perp}\mathbin{\Vert} C_{2x}\}\)\(\bigr\}\)}{
  \MOOJointRow{\{E\mathbin{\Vert} E\}}{(0,0,1)}{0}{B}{(0,0,0)}{(0,0,0)}
  \MOOJointRow{\{E\mathbin{\Vert} \sigma_{y}\}}{(0,0,-1)}{0}{-B}{(0,0,0)}{(0,0,0)}
}
\MOOJointClass{2}{c}{\(G_{c}=\bigl\{\)\(\{E\mathbin{\Vert} E\}\),\allowbreak{} \(\{E\mathbin{\Vert} \sigma_{y}\}\),\allowbreak{} \(\{\Theta\mathbin{\Vert} C_{2y}\}\),\allowbreak{} \(\{\Theta\mathbin{\Vert} I\}\),\allowbreak{} \(\{C_{2\perp}\Theta\mathbin{\Vert} C_{2z}\}\),\allowbreak{} \(\{C_{2\perp}\Theta\mathbin{\Vert} \sigma_{x}\}\),\allowbreak{} \(\{C_{2\perp}\mathbin{\Vert} C_{2x}\}\),\allowbreak{} \(\{C_{2\perp}\mathbin{\Vert} \sigma_{z}\}\)\(\bigr\}\)}{
  \MOOJointRow{\{E\mathbin{\Vert} E\}}{(0,1,0)}{0}{0}{(0,0,0)}{(0,0,0)}
  \MOOJointRow{\{E\mathbin{\Vert} C_{2z}\}}{(0,-1,0)}{0}{0}{(0,0,0)}{(0,0,0)}
}
\MOOJointClass{4}{d}{\(G_{d}=\bigl\{\)\(\{E\mathbin{\Vert} E\}\),\allowbreak{} \(\{\Theta\mathbin{\Vert} I\}\),\allowbreak{} \(\{C_{2\perp}\Theta\mathbin{\Vert} \sigma_{x}\}\),\allowbreak{} \(\{C_{2\perp}\mathbin{\Vert} C_{2x}\}\)\(\bigr\}\)}{
  \MOOJointRow{\{E\mathbin{\Vert} E\}}{(0,n_{y},n_{z})}{0}{B}{(0,0,0)}{(0,0,0)}
  \MOOJointRow{\{E\mathbin{\Vert} C_{2z}\}}{(0,-n_{y},n_{z})}{0}{B}{(0,0,0)}{(0,0,0)}
  \MOOJointRow{\{E\mathbin{\Vert} \sigma_{y}\}}{(0,n_{y},-n_{z})}{0}{-B}{(0,0,0)}{(0,0,0)}
  \MOOJointRow{\{E\mathbin{\Vert} \sigma_{x}\}}{(0,-n_{y},-n_{z})}{0}{-B}{(0,0,0)}{(0,0,0)}
}
\MOOJointClass{4}{e}{\(G_{e}=\bigl\{\)\(\{E\mathbin{\Vert} E\}\),\allowbreak{} \(\{\Theta\mathbin{\Vert} I\}\),\allowbreak{} \(\{C_{2\perp}\Theta\mathbin{\Vert} C_{2z}\}\),\allowbreak{} \(\{C_{2\perp}\mathbin{\Vert} \sigma_{z}\}\)\(\bigr\}\)}{
  \MOOJointRow{\{E\mathbin{\Vert} E\}}{(n_{x},n_{y},0)}{0}{0}{(0,0,0)}{(0,0,0)}
  \MOOJointRow{\{E\mathbin{\Vert} C_{2z}\}}{(-n_{x},-n_{y},0)}{0}{0}{(0,0,0)}{(0,0,0)}
  \MOOJointRow{\{E\mathbin{\Vert} \sigma_{y}\}}{(-n_{x},n_{y},0)}{0}{0}{(0,0,0)}{(0,0,0)}
  \MOOJointRow{\{E\mathbin{\Vert} \sigma_{x}\}}{(n_{x},-n_{y},0)}{0}{0}{(0,0,0)}{(0,0,0)}
}
\MOOJointClass{4}{f}{\(G_{f}=\bigl\{\)\(\{E\mathbin{\Vert} E\}\),\allowbreak{} \(\{\Theta\mathbin{\Vert} I\}\),\allowbreak{} \(\{C_{2\perp}\Theta\mathbin{\Vert} \sigma_{y}\}\),\allowbreak{} \(\{C_{2\perp}\mathbin{\Vert} C_{2y}\}\)\(\bigr\}\)}{
  \MOOJointRow{\{E\mathbin{\Vert} E\}}{(n_{x},0,n_{z})}{0}{B}{(0,0,0)}{(0,0,0)}
  \MOOJointRow{\{E\mathbin{\Vert} C_{2z}\}}{(-n_{x},0,n_{z})}{0}{B}{(0,0,0)}{(0,0,0)}
  \MOOJointRow{\{E\mathbin{\Vert} \sigma_{y}\}}{(-n_{x},0,-n_{z})}{0}{-B}{(0,0,0)}{(0,0,0)}
  \MOOJointRow{\{E\mathbin{\Vert} \sigma_{x}\}}{(n_{x},0,-n_{z})}{0}{-B}{(0,0,0)}{(0,0,0)}
}
\MOOJointClass{8}{g}{\(G_{g}=\bigl\{\)\(\{E\mathbin{\Vert} E\}\),\allowbreak{} \(\{\Theta\mathbin{\Vert} I\}\)\(\bigr\}\)}{
  \MOOJointRow{\{E\mathbin{\Vert} E\}}{(n_{x},n_{y},n_{z})}{0}{B}{(0,0,0)}{(0,0,0)}
  \MOOJointRow{\{E\mathbin{\Vert} C_{2z}\}}{(-n_{x},-n_{y},n_{z})}{0}{B}{(0,0,0)}{(0,0,0)}
  \MOOJointRow{\{E\mathbin{\Vert} \sigma_{y}\}}{(-n_{x},n_{y},-n_{z})}{0}{-B}{(0,0,0)}{(0,0,0)}
  \MOOJointRow{\{E\mathbin{\Vert} \sigma_{x}\}}{(n_{x},-n_{y},-n_{z})}{0}{-B}{(0,0,0)}{(0,0,0)}
  \MOOJointRow{\{C_{2\perp}\Theta\mathbin{\Vert} E\}}{(-n_{x},-n_{y},-n_{z})}{0}{-B}{(0,0,0)}{(0,0,0)}
  \MOOJointRow{\{C_{2\perp}\Theta\mathbin{\Vert} C_{2z}\}}{(n_{x},n_{y},-n_{z})}{0}{-B}{(0,0,0)}{(0,0,0)}
  \MOOJointRow{\{C_{2\perp}\Theta\mathbin{\Vert} \sigma_{y}\}}{(n_{x},-n_{y},n_{z})}{0}{B}{(0,0,0)}{(0,0,0)}
  \MOOJointRow{\{C_{2\perp}\Theta\mathbin{\Vert} \sigma_{x}\}}{(-n_{x},n_{y},n_{z})}{0}{B}{(0,0,0)}{(0,0,0)}
}
\MOOJointEndTable

\MOOJointTable{Wyckoff MOOs and tensorial forms for \mbox{\texttt{49.1.2.4.L}}, \mbox{\texttt{50.1.2.4.L}}, \mbox{\texttt{51.1.2.6.L}}, \mbox{\texttt{52.1.2.6.L}}, \mbox{\texttt{53.1.2.7.L}}, \mbox{\texttt{54.1.2.5.L}}, \mbox{\texttt{55.1.2.4.L}}, \mbox{\texttt{57.1.2.6.L}}, \mbox{\texttt{58.1.2.4.L}}, \mbox{\texttt{60.1.2.5.L}}, \mbox{\texttt{61.1.2.3.L}}, \mbox{\texttt{62.1.2.6.L}}, \mbox{\texttt{63.1.2.6.L}}, \mbox{\texttt{64.1.2.7.L}}, \mbox{\texttt{66.1.2.4.L}}, \mbox{\texttt{67.1.2.5.L}}, \mbox{\texttt{69.1.2.3.L}}, \mbox{\texttt{72.1.2.4.L}}}{tab:magnetic-orientation-035,tab:moo-responses-035}
\MOOJointClass{2}{a}{\(G_{a}=\bigl\{\)\(\{E\mathbin{\Vert} E\}\),\allowbreak{} \(\{E\mathbin{\Vert} I\}\),\allowbreak{} \(\{\Theta\mathbin{\Vert} C_{2y}\}\),\allowbreak{} \(\{\Theta\mathbin{\Vert} \sigma_{y}\}\),\allowbreak{} \(\{C_{2\perp}\Theta\mathbin{\Vert} C_{2x}\}\),\allowbreak{} \(\{C_{2\perp}\Theta\mathbin{\Vert} \sigma_{x}\}\),\allowbreak{} \(\{C_{2\perp}\mathbin{\Vert} C_{2z}\}\),\allowbreak{} \(\{C_{2\perp}\mathbin{\Vert} \sigma_{z}\}\)\(\bigr\}\)}{
  \MOOJointRow{\{E\mathbin{\Vert} E\}}{(0,1,0)}{0}{0}{(0,0,0)}{(0,0,M_{1})}
  \MOOJointRow{\{E\mathbin{\Vert} C_{2x}\}}{(0,-1,0)}{0}{0}{(0,0,0)}{(0,0,-M_{1})}
}
\MOOJointClass{2}{b}{\(G_{b}=\bigl\{\)\(\{E\mathbin{\Vert} E\}\),\allowbreak{} \(\{E\mathbin{\Vert} C_{2x}\}\),\allowbreak{} \(\{E\mathbin{\Vert} I\}\),\allowbreak{} \(\{E\mathbin{\Vert} \sigma_{x}\}\),\allowbreak{} \(\{C_{2\perp}\mathbin{\Vert} C_{2z}\}\),\allowbreak{} \(\{C_{2\perp}\mathbin{\Vert} C_{2y}\}\),\allowbreak{} \(\{C_{2\perp}\mathbin{\Vert} \sigma_{z}\}\),\allowbreak{} \(\{C_{2\perp}\mathbin{\Vert} \sigma_{y}\}\)\(\bigr\}\)}{
  \MOOJointRow{\{E\mathbin{\Vert} E\}}{(1,0,0)}{0}{0}{(0,0,0)}{(0,0,0)}
  \MOOJointRow{\{\Theta\mathbin{\Vert} C_{2z}\}}{(-1,0,0)}{0}{0}{(0,0,0)}{(0,0,0)}
}
\MOOJointClass{2}{c}{\(G_{c}=\bigl\{\)\(\{E\mathbin{\Vert} E\}\),\allowbreak{} \(\{E\mathbin{\Vert} I\}\),\allowbreak{} \(\{\Theta\mathbin{\Vert} C_{2z}\}\),\allowbreak{} \(\{\Theta\mathbin{\Vert} \sigma_{z}\}\),\allowbreak{} \(\{C_{2\perp}\Theta\mathbin{\Vert} C_{2x}\}\),\allowbreak{} \(\{C_{2\perp}\Theta\mathbin{\Vert} \sigma_{x}\}\),\allowbreak{} \(\{C_{2\perp}\mathbin{\Vert} C_{2y}\}\),\allowbreak{} \(\{C_{2\perp}\mathbin{\Vert} \sigma_{y}\}\)\(\bigr\}\)}{
  \MOOJointRow{\{E\mathbin{\Vert} E\}}{(0,0,1)}{0}{0}{(0,0,0)}{(0,M_{1},0)}
  \MOOJointRow{\{E\mathbin{\Vert} C_{2x}\}}{(0,0,-1)}{0}{0}{(0,0,0)}{(0,-M_{1},0)}
}
\MOOJointClass{4}{d}{\(G_{d}=\bigl\{\)\(\{E\mathbin{\Vert} E\}\),\allowbreak{} \(\{E\mathbin{\Vert} I\}\),\allowbreak{} \(\{C_{2\perp}\mathbin{\Vert} C_{2y}\}\),\allowbreak{} \(\{C_{2\perp}\mathbin{\Vert} \sigma_{y}\}\)\(\bigr\}\)}{
  \MOOJointRow{\{E\mathbin{\Vert} E\}}{(n_{x},0,n_{z})}{0}{0}{(0,0,0)}{(0,M_{1},0)}
  \MOOJointRow{\{E\mathbin{\Vert} C_{2x}\}}{(n_{x},0,-n_{z})}{0}{0}{(0,0,0)}{(0,-M_{1},0)}
  \MOOJointRow{\{\Theta\mathbin{\Vert} C_{2z}\}}{(-n_{x},0,n_{z})}{0}{0}{(0,0,0)}{(0,M_{1},0)}
  \MOOJointRow{\{\Theta\mathbin{\Vert} C_{2y}\}}{(-n_{x},0,-n_{z})}{0}{0}{(0,0,0)}{(0,-M_{1},0)}
}
\MOOJointClass{4}{e}{\(G_{e}=\bigl\{\)\(\{E\mathbin{\Vert} E\}\),\allowbreak{} \(\{E\mathbin{\Vert} I\}\),\allowbreak{} \(\{C_{2\perp}\Theta\mathbin{\Vert} C_{2x}\}\),\allowbreak{} \(\{C_{2\perp}\Theta\mathbin{\Vert} \sigma_{x}\}\)\(\bigr\}\)}{
  \MOOJointRow{\{E\mathbin{\Vert} E\}}{(0,n_{y},n_{z})}{0}{0}{(0,0,0)}{(0,M_{2},M_{1})}
  \MOOJointRow{\{E\mathbin{\Vert} C_{2x}\}}{(0,-n_{y},-n_{z})}{0}{0}{(0,0,0)}{(0,-M_{2},-M_{1})}
  \MOOJointRow{\{\Theta\mathbin{\Vert} C_{2z}\}}{(0,-n_{y},n_{z})}{0}{0}{(0,0,0)}{(0,M_{2},-M_{1})}
  \MOOJointRow{\{\Theta\mathbin{\Vert} C_{2y}\}}{(0,n_{y},-n_{z})}{0}{0}{(0,0,0)}{(0,-M_{2},M_{1})}
}
\MOOJointClass{4}{f}{\(G_{f}=\bigl\{\)\(\{E\mathbin{\Vert} E\}\),\allowbreak{} \(\{E\mathbin{\Vert} I\}\),\allowbreak{} \(\{C_{2\perp}\mathbin{\Vert} C_{2z}\}\),\allowbreak{} \(\{C_{2\perp}\mathbin{\Vert} \sigma_{z}\}\)\(\bigr\}\)}{
  \MOOJointRow{\{E\mathbin{\Vert} E\}}{(n_{x},n_{y},0)}{0}{0}{(0,0,0)}{(0,0,M_{1})}
  \MOOJointRow{\{E\mathbin{\Vert} C_{2x}\}}{(n_{x},-n_{y},0)}{0}{0}{(0,0,0)}{(0,0,-M_{1})}
  \MOOJointRow{\{\Theta\mathbin{\Vert} C_{2z}\}}{(-n_{x},-n_{y},0)}{0}{0}{(0,0,0)}{(0,0,-M_{1})}
  \MOOJointRow{\{\Theta\mathbin{\Vert} C_{2y}\}}{(-n_{x},n_{y},0)}{0}{0}{(0,0,0)}{(0,0,M_{1})}
}
\MOOJointClass{8}{g}{\(G_{g}=\bigl\{\)\(\{E\mathbin{\Vert} E\}\),\allowbreak{} \(\{E\mathbin{\Vert} I\}\)\(\bigr\}\)}{
  \MOOJointRow{\{E\mathbin{\Vert} E\}}{(n_{x},n_{y},n_{z})}{0}{0}{(0,0,0)}{(M_{3},M_{2},M_{1})}
  \MOOJointRow{\{E\mathbin{\Vert} C_{2x}\}}{(n_{x},-n_{y},-n_{z})}{0}{0}{(0,0,0)}{(M_{3},-M_{2},-M_{1})}
  \MOOJointRow{\{\Theta\mathbin{\Vert} C_{2z}\}}{(-n_{x},-n_{y},n_{z})}{0}{0}{(0,0,0)}{(M_{3},M_{2},-M_{1})}
  \MOOJointRow{\{\Theta\mathbin{\Vert} C_{2y}\}}{(-n_{x},n_{y},-n_{z})}{0}{0}{(0,0,0)}{(M_{3},-M_{2},M_{1})}
  \MOOJointRow{\{C_{2\perp}\Theta\mathbin{\Vert} E\}}{(-n_{x},-n_{y},-n_{z})}{0}{0}{(0,0,0)}{(-M_{3},-M_{2},-M_{1})}
  \MOOJointRow{\{C_{2\perp}\Theta\mathbin{\Vert} C_{2x}\}}{(-n_{x},n_{y},n_{z})}{0}{0}{(0,0,0)}{(-M_{3},M_{2},M_{1})}
  \MOOJointRow{\{C_{2\perp}\mathbin{\Vert} C_{2z}\}}{(n_{x},n_{y},-n_{z})}{0}{0}{(0,0,0)}{(-M_{3},-M_{2},M_{1})}
  \MOOJointRow{\{C_{2\perp}\mathbin{\Vert} C_{2y}\}}{(n_{x},-n_{y},n_{z})}{0}{0}{(0,0,0)}{(-M_{3},M_{2},-M_{1})}
}
\MOOJointEndTable

\MOOJointTable{Wyckoff MOOs and tensorial forms for \mbox{\texttt{75.1.1.1.L}}, \mbox{\texttt{76.1.1.1.L}}, \mbox{\texttt{77.1.1.1.L}}, \mbox{\texttt{78.1.1.1.L}}, \mbox{\texttt{79.1.1.1.L}}, \mbox{\texttt{80.1.1.1.L}}}{tab:magnetic-orientation-041,tab:moo-responses-041}
\MOOJointClass{2}{a}{\(G_{a}=\bigl\{\)\(\{E\mathbin{\Vert} E\}\),\allowbreak{} \(\{E\mathbin{\Vert} C_{2z}\}\),\allowbreak{} \(\{E\mathbin{\Vert} C_{4z}^{+}\}\),\allowbreak{} \(\{E\mathbin{\Vert} C_{4z}^{-}\}\)\(\bigr\}\)}{
  \MOOJointRow{\{E\mathbin{\Vert} E\}}{(0,0,1)}{A}{B}{(0,0,P_{1})}{(0,0,M_{1})}
  \MOOJointRow{\{C_{2\perp}\Theta\mathbin{\Vert} E\}}{(0,0,-1)}{A}{-B}{(0,0,P_{1})}{(0,0,-M_{1})}
}
\MOOJointClass{4}{b}{\(G_{b}=\bigl\{\)\(\{E\mathbin{\Vert} E\}\),\allowbreak{} \(\{C_{2\perp}\Theta\mathbin{\Vert} C_{2z}\}\)\(\bigr\}\)}{
  \MOOJointRow{\{E\mathbin{\Vert} E\}}{(n_{x},n_{y},0)}{A}{0}{(0,0,P_{1})}{(M_{2},M_{1},0)}
  \MOOJointRow{\{E\mathbin{\Vert} C_{2z}\}}{(-n_{x},-n_{y},0)}{A}{0}{(0,0,P_{1})}{(-M_{2},-M_{1},0)}
  \MOOJointRow{\{E\mathbin{\Vert} C_{4z}^{+}\}}{(-n_{y},n_{x},0)}{A}{0}{(0,0,P_{1})}{(-M_{1},M_{2},0)}
  \MOOJointRow{\{E\mathbin{\Vert} C_{4z}^{-}\}}{(n_{y},-n_{x},0)}{A}{0}{(0,0,P_{1})}{(M_{1},-M_{2},0)}
}
\MOOJointClass{8}{c}{\(G_{c}=\bigl\{\)\(\{E\mathbin{\Vert} E\}\)\(\bigr\}\)}{
  \MOOJointRow{\{E\mathbin{\Vert} E\}}{(n_{x},n_{y},n_{z})}{A}{B}{(P_{3},P_{2},P_{1})}{(M_{3},M_{2},M_{1})}
  \MOOJointRow{\{E\mathbin{\Vert} C_{2z}\}}{(-n_{x},-n_{y},n_{z})}{A}{B}{(-P_{3},-P_{2},P_{1})}{(-M_{3},-M_{2},M_{1})}
  \MOOJointRow{\{E\mathbin{\Vert} C_{4z}^{+}\}}{(-n_{y},n_{x},n_{z})}{A}{B}{(-P_{2},P_{3},P_{1})}{(-M_{2},M_{3},M_{1})}
  \MOOJointRow{\{E\mathbin{\Vert} C_{4z}^{-}\}}{(n_{y},-n_{x},n_{z})}{A}{B}{(P_{2},-P_{3},P_{1})}{(M_{2},-M_{3},M_{1})}
  \MOOJointRow{\{C_{2\perp}\Theta\mathbin{\Vert} E\}}{(-n_{x},-n_{y},-n_{z})}{A}{-B}{(P_{3},P_{2},P_{1})}{(-M_{3},-M_{2},-M_{1})}
  \MOOJointRow{\{C_{2\perp}\Theta\mathbin{\Vert} C_{2z}\}}{(n_{x},n_{y},-n_{z})}{A}{-B}{(-P_{3},-P_{2},P_{1})}{(M_{3},M_{2},-M_{1})}
  \MOOJointRow{\{C_{2\perp}\Theta\mathbin{\Vert} C_{4z}^{+}\}}{(n_{y},-n_{x},-n_{z})}{A}{-B}{(-P_{2},P_{3},P_{1})}{(M_{2},-M_{3},-M_{1})}
  \MOOJointRow{\{C_{2\perp}\Theta\mathbin{\Vert} C_{4z}^{-}\}}{(-n_{y},n_{x},-n_{z})}{A}{-B}{(P_{2},-P_{3},P_{1})}{(-M_{2},M_{3},-M_{1})}
}
\MOOJointEndTable

\MOOJointTable{Wyckoff MOOs and tensorial forms for \mbox{\texttt{75.1.2.1.L}}, \mbox{\texttt{76.1.2.1.L}}, \mbox{\texttt{77.1.2.1.L}}, \mbox{\texttt{78.1.2.1.L}}, \mbox{\texttt{79.1.2.1.L}}, \mbox{\texttt{80.1.2.1.L}}}{tab:magnetic-orientation-042,tab:moo-responses-042}
\MOOJointClass{2}{a}{\(G_{a}=\bigl\{\)\(\{E\mathbin{\Vert} E\}\),\allowbreak{} \(\{E\mathbin{\Vert} C_{2z}\}\),\allowbreak{} \(\{\Theta\mathbin{\Vert} C_{4z}^{+}\}\),\allowbreak{} \(\{\Theta\mathbin{\Vert} C_{4z}^{-}\}\)\(\bigr\}\)}{
  \MOOJointRow{\{E\mathbin{\Vert} E\}}{(0,0,1)}{A}{0}{(0,0,P_{1})}{(0,0,0)}
  \MOOJointRow{\{C_{2\perp}\Theta\mathbin{\Vert} E\}}{(0,0,-1)}{A}{0}{(0,0,P_{1})}{(0,0,0)}
}
\MOOJointClass{4}{b}{\(G_{b}=\bigl\{\)\(\{E\mathbin{\Vert} E\}\),\allowbreak{} \(\{C_{2\perp}\Theta\mathbin{\Vert} C_{2z}\}\)\(\bigr\}\)}{
  \MOOJointRow{\{E\mathbin{\Vert} E\}}{(n_{x},n_{y},0)}{A}{0}{(0,0,P_{1})}{(M_{2},M_{1},0)}
  \MOOJointRow{\{E\mathbin{\Vert} C_{2z}\}}{(-n_{x},-n_{y},0)}{A}{0}{(0,0,P_{1})}{(-M_{2},-M_{1},0)}
  \MOOJointRow{\{\Theta\mathbin{\Vert} C_{4z}^{+}\}}{(-n_{y},n_{x},0)}{A}{0}{(0,0,P_{1})}{(M_{1},-M_{2},0)}
  \MOOJointRow{\{\Theta\mathbin{\Vert} C_{4z}^{-}\}}{(n_{y},-n_{x},0)}{A}{0}{(0,0,P_{1})}{(-M_{1},M_{2},0)}
}
\MOOJointClass{8}{c}{\(G_{c}=\bigl\{\)\(\{E\mathbin{\Vert} E\}\)\(\bigr\}\)}{
  \MOOJointRow{\{E\mathbin{\Vert} E\}}{(n_{x},n_{y},n_{z})}{A}{B}{(P_{3},P_{2},P_{1})}{(M_{3},M_{2},M_{1})}
  \MOOJointRow{\{E\mathbin{\Vert} C_{2z}\}}{(-n_{x},-n_{y},n_{z})}{A}{B}{(-P_{3},-P_{2},P_{1})}{(-M_{3},-M_{2},M_{1})}
  \MOOJointRow{\{\Theta\mathbin{\Vert} C_{4z}^{+}\}}{(-n_{y},n_{x},n_{z})}{A}{-B}{(-P_{2},P_{3},P_{1})}{(M_{2},-M_{3},-M_{1})}
  \MOOJointRow{\{\Theta\mathbin{\Vert} C_{4z}^{-}\}}{(n_{y},-n_{x},n_{z})}{A}{-B}{(P_{2},-P_{3},P_{1})}{(-M_{2},M_{3},-M_{1})}
  \MOOJointRow{\{C_{2\perp}\Theta\mathbin{\Vert} E\}}{(-n_{x},-n_{y},-n_{z})}{A}{-B}{(P_{3},P_{2},P_{1})}{(-M_{3},-M_{2},-M_{1})}
  \MOOJointRow{\{C_{2\perp}\Theta\mathbin{\Vert} C_{2z}\}}{(n_{x},n_{y},-n_{z})}{A}{-B}{(-P_{3},-P_{2},P_{1})}{(M_{3},M_{2},-M_{1})}
  \MOOJointRow{\{C_{2\perp}\mathbin{\Vert} C_{4z}^{+}\}}{(n_{y},-n_{x},-n_{z})}{A}{B}{(-P_{2},P_{3},P_{1})}{(-M_{2},M_{3},M_{1})}
  \MOOJointRow{\{C_{2\perp}\mathbin{\Vert} C_{4z}^{-}\}}{(-n_{y},n_{x},-n_{z})}{A}{B}{(P_{2},-P_{3},P_{1})}{(M_{2},-M_{3},M_{1})}
}
\MOOJointEndTable

\MOOJointTable{Wyckoff MOOs and tensorial forms for \mbox{\texttt{75.2.1.1.L}}, \mbox{\texttt{75.2.1.2.L}}, \mbox{\texttt{75.2.1.3.L}}, \mbox{\texttt{75.2.1.4.L}}, \mbox{\texttt{76.2.1.1.L}}, \mbox{\texttt{77.2.1.1.L}}, \mbox{\texttt{77.2.1.2.L}}, \mbox{\texttt{77.2.1.3.L}}, \mbox{\texttt{77.2.1.4.L}}, \mbox{\texttt{78.2.1.1.L}}, \mbox{\texttt{79.2.1.1.L}}, \mbox{\texttt{79.2.1.2.L}}, \mbox{\texttt{80.2.1.1.L}}, \mbox{\texttt{80.2.1.2.L}}}{tab:magnetic-orientation-043,tab:moo-responses-043}
\MOOJointClass{2}{a}{\(G_{a}=\bigl\{\)\(\{E\mathbin{\Vert} E\}\),\allowbreak{} \(\{E\mathbin{\Vert} C_{2z}\}\),\allowbreak{} \(\{E\mathbin{\Vert} C_{4z}^{+}\}\),\allowbreak{} \(\{E\mathbin{\Vert} C_{4z}^{-}\}\),\allowbreak{} \(\{\Theta\mathbin{\Vert} E\}\),\allowbreak{} \(\{\Theta\mathbin{\Vert} C_{2z}\}\),\allowbreak{} \(\{\Theta\mathbin{\Vert} C_{4z}^{+}\}\),\allowbreak{} \(\{\Theta\mathbin{\Vert} C_{4z}^{-}\}\)\(\bigr\}\)}{
  \MOOJointRow{\{E\mathbin{\Vert} E\}}{(0,0,1)}{A}{0}{(0,0,P_{1})}{(0,0,0)}
  \MOOJointRow{\{C_{2\perp}\Theta\mathbin{\Vert} E\}}{(0,0,-1)}{A}{0}{(0,0,P_{1})}{(0,0,0)}
}
\MOOJointClass{4}{b}{\(G_{b}=\bigl\{\)\(\{E\mathbin{\Vert} E\}\),\allowbreak{} \(\{\Theta\mathbin{\Vert} E\}\),\allowbreak{} \(\{C_{2\perp}\Theta\mathbin{\Vert} C_{2z}\}\),\allowbreak{} \(\{C_{2\perp}\mathbin{\Vert} C_{2z}\}\)\(\bigr\}\)}{
  \MOOJointRow{\{E\mathbin{\Vert} E\}}{(n_{x},n_{y},0)}{A}{0}{(0,0,P_{1})}{(0,0,0)}
  \MOOJointRow{\{E\mathbin{\Vert} C_{2z}\}}{(-n_{x},-n_{y},0)}{A}{0}{(0,0,P_{1})}{(0,0,0)}
  \MOOJointRow{\{E\mathbin{\Vert} C_{4z}^{+}\}}{(-n_{y},n_{x},0)}{A}{0}{(0,0,P_{1})}{(0,0,0)}
  \MOOJointRow{\{E\mathbin{\Vert} C_{4z}^{-}\}}{(n_{y},-n_{x},0)}{A}{0}{(0,0,P_{1})}{(0,0,0)}
}
\MOOJointClass{8}{c}{\(G_{c}=\bigl\{\)\(\{E\mathbin{\Vert} E\}\),\allowbreak{} \(\{\Theta\mathbin{\Vert} E\}\)\(\bigr\}\)}{
  \MOOJointRow{\{E\mathbin{\Vert} E\}}{(n_{x},n_{y},n_{z})}{A}{0}{(P_{3},P_{2},P_{1})}{(0,0,0)}
  \MOOJointRow{\{E\mathbin{\Vert} C_{2z}\}}{(-n_{x},-n_{y},n_{z})}{A}{0}{(-P_{3},-P_{2},P_{1})}{(0,0,0)}
  \MOOJointRow{\{E\mathbin{\Vert} C_{4z}^{+}\}}{(-n_{y},n_{x},n_{z})}{A}{0}{(-P_{2},P_{3},P_{1})}{(0,0,0)}
  \MOOJointRow{\{E\mathbin{\Vert} C_{4z}^{-}\}}{(n_{y},-n_{x},n_{z})}{A}{0}{(P_{2},-P_{3},P_{1})}{(0,0,0)}
  \MOOJointRow{\{C_{2\perp}\Theta\mathbin{\Vert} E\}}{(-n_{x},-n_{y},-n_{z})}{A}{0}{(P_{3},P_{2},P_{1})}{(0,0,0)}
  \MOOJointRow{\{C_{2\perp}\Theta\mathbin{\Vert} C_{2z}\}}{(n_{x},n_{y},-n_{z})}{A}{0}{(-P_{3},-P_{2},P_{1})}{(0,0,0)}
  \MOOJointRow{\{C_{2\perp}\Theta\mathbin{\Vert} C_{4z}^{+}\}}{(n_{y},-n_{x},-n_{z})}{A}{0}{(-P_{2},P_{3},P_{1})}{(0,0,0)}
  \MOOJointRow{\{C_{2\perp}\Theta\mathbin{\Vert} C_{4z}^{-}\}}{(-n_{y},n_{x},-n_{z})}{A}{0}{(P_{2},-P_{3},P_{1})}{(0,0,0)}
}
\MOOJointEndTable

\MOOJointTable{Wyckoff MOOs and tensorial forms for \mbox{\texttt{81.1.1.1.L}}, \mbox{\texttt{82.1.1.1.L}}}{tab:magnetic-orientation-044,tab:moo-responses-044}
\MOOJointClass{2}{a}{\(G_{a}=\bigl\{\)\(\{E\mathbin{\Vert} E\}\),\allowbreak{} \(\{E\mathbin{\Vert} C_{2z}\}\),\allowbreak{} \(\{E\mathbin{\Vert} S_{4z}^{-}\}\),\allowbreak{} \(\{E\mathbin{\Vert} S_{4z}^{+}\}\)\(\bigr\}\)}{
  \MOOJointRow{\{E\mathbin{\Vert} E\}}{(0,0,1)}{0}{0}{(0,0,0)}{(0,0,M_{1})}
  \MOOJointRow{\{C_{2\perp}\Theta\mathbin{\Vert} E\}}{(0,0,-1)}{0}{0}{(0,0,0)}{(0,0,-M_{1})}
}
\MOOJointClass{4}{b}{\(G_{b}=\bigl\{\)\(\{E\mathbin{\Vert} E\}\),\allowbreak{} \(\{C_{2\perp}\Theta\mathbin{\Vert} C_{2z}\}\)\(\bigr\}\)}{
  \MOOJointRow{\{E\mathbin{\Vert} E\}}{(n_{x},n_{y},0)}{A}{0}{(0,0,P_{1})}{(M_{2},M_{1},0)}
  \MOOJointRow{\{E\mathbin{\Vert} C_{2z}\}}{(-n_{x},-n_{y},0)}{A}{0}{(0,0,P_{1})}{(-M_{2},-M_{1},0)}
  \MOOJointRow{\{E\mathbin{\Vert} S_{4z}^{-}\}}{(-n_{y},n_{x},0)}{-A}{0}{(0,0,-P_{1})}{(-M_{1},M_{2},0)}
  \MOOJointRow{\{E\mathbin{\Vert} S_{4z}^{+}\}}{(n_{y},-n_{x},0)}{-A}{0}{(0,0,-P_{1})}{(M_{1},-M_{2},0)}
}
\MOOJointClass{8}{c}{\(G_{c}=\bigl\{\)\(\{E\mathbin{\Vert} E\}\)\(\bigr\}\)}{
  \MOOJointRow{\{E\mathbin{\Vert} E\}}{(n_{x},n_{y},n_{z})}{A}{B}{(P_{3},P_{2},P_{1})}{(M_{3},M_{2},M_{1})}
  \MOOJointRow{\{E\mathbin{\Vert} C_{2z}\}}{(-n_{x},-n_{y},n_{z})}{A}{B}{(-P_{3},-P_{2},P_{1})}{(-M_{3},-M_{2},M_{1})}
  \MOOJointRow{\{E\mathbin{\Vert} S_{4z}^{-}\}}{(-n_{y},n_{x},n_{z})}{-A}{-B}{(P_{2},-P_{3},-P_{1})}{(-M_{2},M_{3},M_{1})}
  \MOOJointRow{\{E\mathbin{\Vert} S_{4z}^{+}\}}{(n_{y},-n_{x},n_{z})}{-A}{-B}{(-P_{2},P_{3},-P_{1})}{(M_{2},-M_{3},M_{1})}
  \MOOJointRow{\{C_{2\perp}\Theta\mathbin{\Vert} E\}}{(-n_{x},-n_{y},-n_{z})}{A}{-B}{(P_{3},P_{2},P_{1})}{(-M_{3},-M_{2},-M_{1})}
  \MOOJointRow{\{C_{2\perp}\Theta\mathbin{\Vert} C_{2z}\}}{(n_{x},n_{y},-n_{z})}{A}{-B}{(-P_{3},-P_{2},P_{1})}{(M_{3},M_{2},-M_{1})}
  \MOOJointRow{\{C_{2\perp}\Theta\mathbin{\Vert} S_{4z}^{-}\}}{(n_{y},-n_{x},-n_{z})}{-A}{B}{(P_{2},-P_{3},-P_{1})}{(M_{2},-M_{3},-M_{1})}
  \MOOJointRow{\{C_{2\perp}\Theta\mathbin{\Vert} S_{4z}^{+}\}}{(-n_{y},n_{x},-n_{z})}{-A}{B}{(-P_{2},P_{3},-P_{1})}{(-M_{2},M_{3},-M_{1})}
}
\MOOJointEndTable

\MOOJointTable{Wyckoff MOOs and tensorial forms for \mbox{\texttt{81.1.2.1.L}}, \mbox{\texttt{82.1.2.1.L}}}{tab:magnetic-orientation-045,tab:moo-responses-045}
\MOOJointClass{2}{a}{\(G_{a}=\bigl\{\)\(\{E\mathbin{\Vert} E\}\),\allowbreak{} \(\{E\mathbin{\Vert} C_{2z}\}\),\allowbreak{} \(\{\Theta\mathbin{\Vert} S_{4z}^{-}\}\),\allowbreak{} \(\{\Theta\mathbin{\Vert} S_{4z}^{+}\}\)\(\bigr\}\)}{
  \MOOJointRow{\{E\mathbin{\Vert} E\}}{(0,0,1)}{0}{B}{(0,0,0)}{(0,0,0)}
  \MOOJointRow{\{C_{2\perp}\Theta\mathbin{\Vert} E\}}{(0,0,-1)}{0}{-B}{(0,0,0)}{(0,0,0)}
}
\MOOJointClass{4}{b}{\(G_{b}=\bigl\{\)\(\{E\mathbin{\Vert} E\}\),\allowbreak{} \(\{C_{2\perp}\Theta\mathbin{\Vert} C_{2z}\}\)\(\bigr\}\)}{
  \MOOJointRow{\{E\mathbin{\Vert} E\}}{(n_{x},n_{y},0)}{A}{0}{(0,0,P_{1})}{(M_{2},M_{1},0)}
  \MOOJointRow{\{E\mathbin{\Vert} C_{2z}\}}{(-n_{x},-n_{y},0)}{A}{0}{(0,0,P_{1})}{(-M_{2},-M_{1},0)}
  \MOOJointRow{\{\Theta\mathbin{\Vert} S_{4z}^{-}\}}{(-n_{y},n_{x},0)}{-A}{0}{(0,0,-P_{1})}{(M_{1},-M_{2},0)}
  \MOOJointRow{\{\Theta\mathbin{\Vert} S_{4z}^{+}\}}{(n_{y},-n_{x},0)}{-A}{0}{(0,0,-P_{1})}{(-M_{1},M_{2},0)}
}
\MOOJointClass{8}{c}{\(G_{c}=\bigl\{\)\(\{E\mathbin{\Vert} E\}\)\(\bigr\}\)}{
  \MOOJointRow{\{E\mathbin{\Vert} E\}}{(n_{x},n_{y},n_{z})}{A}{B}{(P_{3},P_{2},P_{1})}{(M_{3},M_{2},M_{1})}
  \MOOJointRow{\{E\mathbin{\Vert} C_{2z}\}}{(-n_{x},-n_{y},n_{z})}{A}{B}{(-P_{3},-P_{2},P_{1})}{(-M_{3},-M_{2},M_{1})}
  \MOOJointRow{\{\Theta\mathbin{\Vert} S_{4z}^{-}\}}{(-n_{y},n_{x},n_{z})}{-A}{B}{(P_{2},-P_{3},-P_{1})}{(M_{2},-M_{3},-M_{1})}
  \MOOJointRow{\{\Theta\mathbin{\Vert} S_{4z}^{+}\}}{(n_{y},-n_{x},n_{z})}{-A}{B}{(-P_{2},P_{3},-P_{1})}{(-M_{2},M_{3},-M_{1})}
  \MOOJointRow{\{C_{2\perp}\Theta\mathbin{\Vert} E\}}{(-n_{x},-n_{y},-n_{z})}{A}{-B}{(P_{3},P_{2},P_{1})}{(-M_{3},-M_{2},-M_{1})}
  \MOOJointRow{\{C_{2\perp}\Theta\mathbin{\Vert} C_{2z}\}}{(n_{x},n_{y},-n_{z})}{A}{-B}{(-P_{3},-P_{2},P_{1})}{(M_{3},M_{2},-M_{1})}
  \MOOJointRow{\{C_{2\perp}\mathbin{\Vert} S_{4z}^{-}\}}{(n_{y},-n_{x},-n_{z})}{-A}{-B}{(P_{2},-P_{3},-P_{1})}{(-M_{2},M_{3},M_{1})}
  \MOOJointRow{\{C_{2\perp}\mathbin{\Vert} S_{4z}^{+}\}}{(-n_{y},n_{x},-n_{z})}{-A}{-B}{(-P_{2},P_{3},-P_{1})}{(M_{2},-M_{3},M_{1})}
}
\MOOJointEndTable

\MOOJointTable{Wyckoff MOOs and tensorial forms for \mbox{\texttt{81.2.1.1.L}}, \mbox{\texttt{81.2.1.2.L}}, \mbox{\texttt{81.2.1.3.L}}, \mbox{\texttt{82.2.1.1.L}}}{tab:magnetic-orientation-046,tab:moo-responses-046}
\MOOJointClass{2}{a}{\(G_{a}=\bigl\{\)\(\{E\mathbin{\Vert} E\}\),\allowbreak{} \(\{E\mathbin{\Vert} C_{2z}\}\),\allowbreak{} \(\{E\mathbin{\Vert} S_{4z}^{-}\}\),\allowbreak{} \(\{E\mathbin{\Vert} S_{4z}^{+}\}\),\allowbreak{} \(\{\Theta\mathbin{\Vert} E\}\),\allowbreak{} \(\{\Theta\mathbin{\Vert} C_{2z}\}\),\allowbreak{} \(\{\Theta\mathbin{\Vert} S_{4z}^{-}\}\),\allowbreak{} \(\{\Theta\mathbin{\Vert} S_{4z}^{+}\}\)\(\bigr\}\)}{
  \MOOJointRow{\{E\mathbin{\Vert} E\}}{(0,0,1)}{0}{0}{(0,0,0)}{(0,0,0)}
  \MOOJointRow{\{C_{2\perp}\Theta\mathbin{\Vert} E\}}{(0,0,-1)}{0}{0}{(0,0,0)}{(0,0,0)}
}
\MOOJointClass{4}{b}{\(G_{b}=\bigl\{\)\(\{E\mathbin{\Vert} E\}\),\allowbreak{} \(\{\Theta\mathbin{\Vert} E\}\),\allowbreak{} \(\{C_{2\perp}\Theta\mathbin{\Vert} C_{2z}\}\),\allowbreak{} \(\{C_{2\perp}\mathbin{\Vert} C_{2z}\}\)\(\bigr\}\)}{
  \MOOJointRow{\{E\mathbin{\Vert} E\}}{(n_{x},n_{y},0)}{A}{0}{(0,0,P_{1})}{(0,0,0)}
  \MOOJointRow{\{E\mathbin{\Vert} C_{2z}\}}{(-n_{x},-n_{y},0)}{A}{0}{(0,0,P_{1})}{(0,0,0)}
  \MOOJointRow{\{E\mathbin{\Vert} S_{4z}^{-}\}}{(-n_{y},n_{x},0)}{-A}{0}{(0,0,-P_{1})}{(0,0,0)}
  \MOOJointRow{\{E\mathbin{\Vert} S_{4z}^{+}\}}{(n_{y},-n_{x},0)}{-A}{0}{(0,0,-P_{1})}{(0,0,0)}
}
\MOOJointClass{8}{c}{\(G_{c}=\bigl\{\)\(\{E\mathbin{\Vert} E\}\),\allowbreak{} \(\{\Theta\mathbin{\Vert} E\}\)\(\bigr\}\)}{
  \MOOJointRow{\{E\mathbin{\Vert} E\}}{(n_{x},n_{y},n_{z})}{A}{0}{(P_{3},P_{2},P_{1})}{(0,0,0)}
  \MOOJointRow{\{E\mathbin{\Vert} C_{2z}\}}{(-n_{x},-n_{y},n_{z})}{A}{0}{(-P_{3},-P_{2},P_{1})}{(0,0,0)}
  \MOOJointRow{\{E\mathbin{\Vert} S_{4z}^{-}\}}{(-n_{y},n_{x},n_{z})}{-A}{0}{(P_{2},-P_{3},-P_{1})}{(0,0,0)}
  \MOOJointRow{\{E\mathbin{\Vert} S_{4z}^{+}\}}{(n_{y},-n_{x},n_{z})}{-A}{0}{(-P_{2},P_{3},-P_{1})}{(0,0,0)}
  \MOOJointRow{\{C_{2\perp}\Theta\mathbin{\Vert} E\}}{(-n_{x},-n_{y},-n_{z})}{A}{0}{(P_{3},P_{2},P_{1})}{(0,0,0)}
  \MOOJointRow{\{C_{2\perp}\Theta\mathbin{\Vert} C_{2z}\}}{(n_{x},n_{y},-n_{z})}{A}{0}{(-P_{3},-P_{2},P_{1})}{(0,0,0)}
  \MOOJointRow{\{C_{2\perp}\Theta\mathbin{\Vert} S_{4z}^{-}\}}{(n_{y},-n_{x},-n_{z})}{-A}{0}{(P_{2},-P_{3},-P_{1})}{(0,0,0)}
  \MOOJointRow{\{C_{2\perp}\Theta\mathbin{\Vert} S_{4z}^{+}\}}{(-n_{y},n_{x},-n_{z})}{-A}{0}{(-P_{2},P_{3},-P_{1})}{(0,0,0)}
}
\MOOJointEndTable

\MOOJointTable{Wyckoff MOOs and tensorial forms for \mbox{\texttt{83.1.1.1.L}}, \mbox{\texttt{84.1.1.1.L}}, \mbox{\texttt{85.1.1.1.L}}, \mbox{\texttt{86.1.1.1.L}}, \mbox{\texttt{87.1.1.1.L}}, \mbox{\texttt{88.1.1.1.L}}}{tab:magnetic-orientation-047,tab:moo-responses-047}
\MOOJointClass{2}{a}{\(G_{a}=\bigl\{\)\(\{E\mathbin{\Vert} E\}\),\allowbreak{} \(\{E\mathbin{\Vert} C_{2z}\}\),\allowbreak{} \(\{E\mathbin{\Vert} C_{4z}^{+}\}\),\allowbreak{} \(\{E\mathbin{\Vert} C_{4z}^{-}\}\),\allowbreak{} \(\{E\mathbin{\Vert} I\}\),\allowbreak{} \(\{E\mathbin{\Vert} \sigma_{z}\}\),\allowbreak{} \(\{E\mathbin{\Vert} S_{4z}^{-}\}\),\allowbreak{} \(\{E\mathbin{\Vert} S_{4z}^{+}\}\)\(\bigr\}\)}{
  \MOOJointRow{\{E\mathbin{\Vert} E\}}{(0,0,1)}{0}{0}{(0,0,0)}{(0,0,M_{1})}
  \MOOJointRow{\{C_{2\perp}\Theta\mathbin{\Vert} E\}}{(0,0,-1)}{0}{0}{(0,0,0)}{(0,0,-M_{1})}
}
\MOOJointClass{4}{b}{\(G_{b}=\bigl\{\)\(\{E\mathbin{\Vert} E\}\),\allowbreak{} \(\{E\mathbin{\Vert} I\}\),\allowbreak{} \(\{C_{2\perp}\Theta\mathbin{\Vert} C_{2z}\}\),\allowbreak{} \(\{C_{2\perp}\Theta\mathbin{\Vert} \sigma_{z}\}\)\(\bigr\}\)}{
  \MOOJointRow{\{E\mathbin{\Vert} E\}}{(n_{x},n_{y},0)}{0}{0}{(0,0,0)}{(M_{2},M_{1},0)}
  \MOOJointRow{\{E\mathbin{\Vert} C_{2z}\}}{(-n_{x},-n_{y},0)}{0}{0}{(0,0,0)}{(-M_{2},-M_{1},0)}
  \MOOJointRow{\{E\mathbin{\Vert} C_{4z}^{+}\}}{(-n_{y},n_{x},0)}{0}{0}{(0,0,0)}{(-M_{1},M_{2},0)}
  \MOOJointRow{\{E\mathbin{\Vert} C_{4z}^{-}\}}{(n_{y},-n_{x},0)}{0}{0}{(0,0,0)}{(M_{1},-M_{2},0)}
}
\MOOJointClass{8}{c}{\(G_{c}=\bigl\{\)\(\{E\mathbin{\Vert} E\}\),\allowbreak{} \(\{E\mathbin{\Vert} I\}\)\(\bigr\}\)}{
  \MOOJointRow{\{E\mathbin{\Vert} E\}}{(n_{x},n_{y},n_{z})}{0}{0}{(0,0,0)}{(M_{3},M_{2},M_{1})}
  \MOOJointRow{\{E\mathbin{\Vert} C_{2z}\}}{(-n_{x},-n_{y},n_{z})}{0}{0}{(0,0,0)}{(-M_{3},-M_{2},M_{1})}
  \MOOJointRow{\{E\mathbin{\Vert} C_{4z}^{+}\}}{(-n_{y},n_{x},n_{z})}{0}{0}{(0,0,0)}{(-M_{2},M_{3},M_{1})}
  \MOOJointRow{\{E\mathbin{\Vert} C_{4z}^{-}\}}{(n_{y},-n_{x},n_{z})}{0}{0}{(0,0,0)}{(M_{2},-M_{3},M_{1})}
  \MOOJointRow{\{C_{2\perp}\Theta\mathbin{\Vert} E\}}{(-n_{x},-n_{y},-n_{z})}{0}{0}{(0,0,0)}{(-M_{3},-M_{2},-M_{1})}
  \MOOJointRow{\{C_{2\perp}\Theta\mathbin{\Vert} C_{2z}\}}{(n_{x},n_{y},-n_{z})}{0}{0}{(0,0,0)}{(M_{3},M_{2},-M_{1})}
  \MOOJointRow{\{C_{2\perp}\Theta\mathbin{\Vert} C_{4z}^{+}\}}{(n_{y},-n_{x},-n_{z})}{0}{0}{(0,0,0)}{(M_{2},-M_{3},-M_{1})}
  \MOOJointRow{\{C_{2\perp}\Theta\mathbin{\Vert} C_{4z}^{-}\}}{(-n_{y},n_{x},-n_{z})}{0}{0}{(0,0,0)}{(-M_{2},M_{3},-M_{1})}
}
\MOOJointEndTable

\MOOJointTable{Wyckoff MOOs and tensorial forms for \mbox{\texttt{83.1.2.1.L}}, \mbox{\texttt{84.1.2.1.L}}, \mbox{\texttt{85.1.2.1.L}}, \mbox{\texttt{86.1.2.1.L}}, \mbox{\texttt{87.1.2.1.L}}, \mbox{\texttt{88.1.2.1.L}}}{tab:magnetic-orientation-048,tab:moo-responses-048}
\MOOJointClass{2}{a}{\(G_{a}=\bigl\{\)\(\{E\mathbin{\Vert} E\}\),\allowbreak{} \(\{E\mathbin{\Vert} C_{2z}\}\),\allowbreak{} \(\{E\mathbin{\Vert} S_{4z}^{-}\}\),\allowbreak{} \(\{E\mathbin{\Vert} S_{4z}^{+}\}\),\allowbreak{} \(\{\Theta\mathbin{\Vert} C_{4z}^{+}\}\),\allowbreak{} \(\{\Theta\mathbin{\Vert} C_{4z}^{-}\}\),\allowbreak{} \(\{\Theta\mathbin{\Vert} \sigma_{z}\}\),\allowbreak{} \(\{\Theta\mathbin{\Vert} I\}\)\(\bigr\}\)}{
  \MOOJointRow{\{E\mathbin{\Vert} E\}}{(0,0,1)}{0}{0}{(0,0,0)}{(0,0,0)}
  \MOOJointRow{\{C_{2\perp}\Theta\mathbin{\Vert} E\}}{(0,0,-1)}{0}{0}{(0,0,0)}{(0,0,0)}
}
\MOOJointClass{4}{b}{\(G_{b}=\bigl\{\)\(\{E\mathbin{\Vert} E\}\),\allowbreak{} \(\{\Theta\mathbin{\Vert} I\}\),\allowbreak{} \(\{C_{2\perp}\Theta\mathbin{\Vert} C_{2z}\}\),\allowbreak{} \(\{C_{2\perp}\mathbin{\Vert} \sigma_{z}\}\)\(\bigr\}\)}{
  \MOOJointRow{\{E\mathbin{\Vert} E\}}{(n_{x},n_{y},0)}{0}{0}{(0,0,0)}{(0,0,0)}
  \MOOJointRow{\{E\mathbin{\Vert} C_{2z}\}}{(-n_{x},-n_{y},0)}{0}{0}{(0,0,0)}{(0,0,0)}
  \MOOJointRow{\{E\mathbin{\Vert} S_{4z}^{-}\}}{(-n_{y},n_{x},0)}{0}{0}{(0,0,0)}{(0,0,0)}
  \MOOJointRow{\{E\mathbin{\Vert} S_{4z}^{+}\}}{(n_{y},-n_{x},0)}{0}{0}{(0,0,0)}{(0,0,0)}
}
\MOOJointClass{8}{c}{\(G_{c}=\bigl\{\)\(\{E\mathbin{\Vert} E\}\),\allowbreak{} \(\{\Theta\mathbin{\Vert} I\}\)\(\bigr\}\)}{
  \MOOJointRow{\{E\mathbin{\Vert} E\}}{(n_{x},n_{y},n_{z})}{0}{B}{(0,0,0)}{(0,0,0)}
  \MOOJointRow{\{E\mathbin{\Vert} C_{2z}\}}{(-n_{x},-n_{y},n_{z})}{0}{B}{(0,0,0)}{(0,0,0)}
  \MOOJointRow{\{E\mathbin{\Vert} S_{4z}^{-}\}}{(-n_{y},n_{x},n_{z})}{0}{-B}{(0,0,0)}{(0,0,0)}
  \MOOJointRow{\{E\mathbin{\Vert} S_{4z}^{+}\}}{(n_{y},-n_{x},n_{z})}{0}{-B}{(0,0,0)}{(0,0,0)}
  \MOOJointRow{\{C_{2\perp}\Theta\mathbin{\Vert} E\}}{(-n_{x},-n_{y},-n_{z})}{0}{-B}{(0,0,0)}{(0,0,0)}
  \MOOJointRow{\{C_{2\perp}\Theta\mathbin{\Vert} C_{2z}\}}{(n_{x},n_{y},-n_{z})}{0}{-B}{(0,0,0)}{(0,0,0)}
  \MOOJointRow{\{C_{2\perp}\Theta\mathbin{\Vert} S_{4z}^{-}\}}{(n_{y},-n_{x},-n_{z})}{0}{B}{(0,0,0)}{(0,0,0)}
  \MOOJointRow{\{C_{2\perp}\Theta\mathbin{\Vert} S_{4z}^{+}\}}{(-n_{y},n_{x},-n_{z})}{0}{B}{(0,0,0)}{(0,0,0)}
}
\MOOJointEndTable

\MOOJointTable{Wyckoff MOOs and tensorial forms for \mbox{\texttt{83.1.2.2.L}}, \mbox{\texttt{84.1.2.2.L}}, \mbox{\texttt{85.1.2.2.L}}, \mbox{\texttt{86.1.2.2.L}}, \mbox{\texttt{87.1.2.2.L}}, \mbox{\texttt{88.1.2.2.L}}}{tab:magnetic-orientation-049,tab:moo-responses-049}
\MOOJointClass{2}{a}{\(G_{a}=\bigl\{\)\(\{E\mathbin{\Vert} E\}\),\allowbreak{} \(\{E\mathbin{\Vert} C_{2z}\}\),\allowbreak{} \(\{E\mathbin{\Vert} C_{4z}^{+}\}\),\allowbreak{} \(\{E\mathbin{\Vert} C_{4z}^{-}\}\),\allowbreak{} \(\{\Theta\mathbin{\Vert} I\}\),\allowbreak{} \(\{\Theta\mathbin{\Vert} \sigma_{z}\}\),\allowbreak{} \(\{\Theta\mathbin{\Vert} S_{4z}^{-}\}\),\allowbreak{} \(\{\Theta\mathbin{\Vert} S_{4z}^{+}\}\)\(\bigr\}\)}{
  \MOOJointRow{\{E\mathbin{\Vert} E\}}{(0,0,1)}{0}{B}{(0,0,0)}{(0,0,0)}
  \MOOJointRow{\{C_{2\perp}\Theta\mathbin{\Vert} E\}}{(0,0,-1)}{0}{-B}{(0,0,0)}{(0,0,0)}
}
\MOOJointClass{4}{b}{\(G_{b}=\bigl\{\)\(\{E\mathbin{\Vert} E\}\),\allowbreak{} \(\{\Theta\mathbin{\Vert} I\}\),\allowbreak{} \(\{C_{2\perp}\Theta\mathbin{\Vert} C_{2z}\}\),\allowbreak{} \(\{C_{2\perp}\mathbin{\Vert} \sigma_{z}\}\)\(\bigr\}\)}{
  \MOOJointRow{\{E\mathbin{\Vert} E\}}{(n_{x},n_{y},0)}{0}{0}{(0,0,0)}{(0,0,0)}
  \MOOJointRow{\{E\mathbin{\Vert} C_{2z}\}}{(-n_{x},-n_{y},0)}{0}{0}{(0,0,0)}{(0,0,0)}
  \MOOJointRow{\{E\mathbin{\Vert} C_{4z}^{+}\}}{(-n_{y},n_{x},0)}{0}{0}{(0,0,0)}{(0,0,0)}
  \MOOJointRow{\{E\mathbin{\Vert} C_{4z}^{-}\}}{(n_{y},-n_{x},0)}{0}{0}{(0,0,0)}{(0,0,0)}
}
\MOOJointClass{8}{c}{\(G_{c}=\bigl\{\)\(\{E\mathbin{\Vert} E\}\),\allowbreak{} \(\{\Theta\mathbin{\Vert} I\}\)\(\bigr\}\)}{
  \MOOJointRow{\{E\mathbin{\Vert} E\}}{(n_{x},n_{y},n_{z})}{0}{B}{(0,0,0)}{(0,0,0)}
  \MOOJointRow{\{E\mathbin{\Vert} C_{2z}\}}{(-n_{x},-n_{y},n_{z})}{0}{B}{(0,0,0)}{(0,0,0)}
  \MOOJointRow{\{E\mathbin{\Vert} C_{4z}^{+}\}}{(-n_{y},n_{x},n_{z})}{0}{B}{(0,0,0)}{(0,0,0)}
  \MOOJointRow{\{E\mathbin{\Vert} C_{4z}^{-}\}}{(n_{y},-n_{x},n_{z})}{0}{B}{(0,0,0)}{(0,0,0)}
  \MOOJointRow{\{C_{2\perp}\Theta\mathbin{\Vert} E\}}{(-n_{x},-n_{y},-n_{z})}{0}{-B}{(0,0,0)}{(0,0,0)}
  \MOOJointRow{\{C_{2\perp}\Theta\mathbin{\Vert} C_{2z}\}}{(n_{x},n_{y},-n_{z})}{0}{-B}{(0,0,0)}{(0,0,0)}
  \MOOJointRow{\{C_{2\perp}\Theta\mathbin{\Vert} C_{4z}^{+}\}}{(n_{y},-n_{x},-n_{z})}{0}{-B}{(0,0,0)}{(0,0,0)}
  \MOOJointRow{\{C_{2\perp}\Theta\mathbin{\Vert} C_{4z}^{-}\}}{(-n_{y},n_{x},-n_{z})}{0}{-B}{(0,0,0)}{(0,0,0)}
}
\MOOJointEndTable

\MOOJointTable{Wyckoff MOOs and tensorial forms for \mbox{\texttt{83.1.2.3.L}}, \mbox{\texttt{84.1.2.3.L}}, \mbox{\texttt{85.1.2.3.L}}, \mbox{\texttt{86.1.2.3.L}}, \mbox{\texttt{87.1.2.3.L}}, \mbox{\texttt{88.1.2.3.L}}}{tab:magnetic-orientation-050,tab:moo-responses-050}
\MOOJointClass{2}{a}{\(G_{a}=\bigl\{\)\(\{E\mathbin{\Vert} E\}\),\allowbreak{} \(\{E\mathbin{\Vert} C_{2z}\}\),\allowbreak{} \(\{E\mathbin{\Vert} I\}\),\allowbreak{} \(\{E\mathbin{\Vert} \sigma_{z}\}\),\allowbreak{} \(\{\Theta\mathbin{\Vert} C_{4z}^{+}\}\),\allowbreak{} \(\{\Theta\mathbin{\Vert} C_{4z}^{-}\}\),\allowbreak{} \(\{\Theta\mathbin{\Vert} S_{4z}^{-}\}\),\allowbreak{} \(\{\Theta\mathbin{\Vert} S_{4z}^{+}\}\)\(\bigr\}\)}{
  \MOOJointRow{\{E\mathbin{\Vert} E\}}{(0,0,1)}{0}{0}{(0,0,0)}{(0,0,0)}
  \MOOJointRow{\{C_{2\perp}\Theta\mathbin{\Vert} E\}}{(0,0,-1)}{0}{0}{(0,0,0)}{(0,0,0)}
}
\MOOJointClass{4}{b}{\(G_{b}=\bigl\{\)\(\{E\mathbin{\Vert} E\}\),\allowbreak{} \(\{E\mathbin{\Vert} I\}\),\allowbreak{} \(\{C_{2\perp}\Theta\mathbin{\Vert} C_{2z}\}\),\allowbreak{} \(\{C_{2\perp}\Theta\mathbin{\Vert} \sigma_{z}\}\)\(\bigr\}\)}{
  \MOOJointRow{\{E\mathbin{\Vert} E\}}{(n_{x},n_{y},0)}{0}{0}{(0,0,0)}{(M_{2},M_{1},0)}
  \MOOJointRow{\{E\mathbin{\Vert} C_{2z}\}}{(-n_{x},-n_{y},0)}{0}{0}{(0,0,0)}{(-M_{2},-M_{1},0)}
  \MOOJointRow{\{\Theta\mathbin{\Vert} C_{4z}^{+}\}}{(-n_{y},n_{x},0)}{0}{0}{(0,0,0)}{(M_{1},-M_{2},0)}
  \MOOJointRow{\{\Theta\mathbin{\Vert} C_{4z}^{-}\}}{(n_{y},-n_{x},0)}{0}{0}{(0,0,0)}{(-M_{1},M_{2},0)}
}
\MOOJointClass{8}{c}{\(G_{c}=\bigl\{\)\(\{E\mathbin{\Vert} E\}\),\allowbreak{} \(\{E\mathbin{\Vert} I\}\)\(\bigr\}\)}{
  \MOOJointRow{\{E\mathbin{\Vert} E\}}{(n_{x},n_{y},n_{z})}{0}{0}{(0,0,0)}{(M_{3},M_{2},M_{1})}
  \MOOJointRow{\{E\mathbin{\Vert} C_{2z}\}}{(-n_{x},-n_{y},n_{z})}{0}{0}{(0,0,0)}{(-M_{3},-M_{2},M_{1})}
  \MOOJointRow{\{\Theta\mathbin{\Vert} C_{4z}^{+}\}}{(-n_{y},n_{x},n_{z})}{0}{0}{(0,0,0)}{(M_{2},-M_{3},-M_{1})}
  \MOOJointRow{\{\Theta\mathbin{\Vert} C_{4z}^{-}\}}{(n_{y},-n_{x},n_{z})}{0}{0}{(0,0,0)}{(-M_{2},M_{3},-M_{1})}
  \MOOJointRow{\{C_{2\perp}\Theta\mathbin{\Vert} E\}}{(-n_{x},-n_{y},-n_{z})}{0}{0}{(0,0,0)}{(-M_{3},-M_{2},-M_{1})}
  \MOOJointRow{\{C_{2\perp}\Theta\mathbin{\Vert} C_{2z}\}}{(n_{x},n_{y},-n_{z})}{0}{0}{(0,0,0)}{(M_{3},M_{2},-M_{1})}
  \MOOJointRow{\{C_{2\perp}\mathbin{\Vert} C_{4z}^{+}\}}{(n_{y},-n_{x},-n_{z})}{0}{0}{(0,0,0)}{(-M_{2},M_{3},M_{1})}
  \MOOJointRow{\{C_{2\perp}\mathbin{\Vert} C_{4z}^{-}\}}{(-n_{y},n_{x},-n_{z})}{0}{0}{(0,0,0)}{(M_{2},-M_{3},M_{1})}
}
\MOOJointEndTable

\MOOJointTable{Wyckoff MOOs and tensorial forms for \mbox{\texttt{83.2.1.1.L}}, \mbox{\texttt{83.2.1.2.L}}, \mbox{\texttt{83.2.1.3.L}}, \mbox{\texttt{83.2.1.4.L}}, \mbox{\texttt{83.2.1.5.L}}, \mbox{\texttt{84.2.1.1.L}}, \mbox{\texttt{84.2.1.2.L}}, \mbox{\texttt{85.2.1.1.L}}, \mbox{\texttt{85.2.1.2.L}}, \mbox{\texttt{86.2.1.1.L}}, \mbox{\texttt{87.2.1.1.L}}, \mbox{\texttt{87.2.1.2.L}}, \mbox{\texttt{87.2.1.3.L}}, \mbox{\texttt{87.2.1.4.L}}}{tab:magnetic-orientation-051,tab:moo-responses-051}
\MOOJointClass{2}{a}{\(G_{a}=\bigl\{\)\(\{E\mathbin{\Vert} E\}\),\allowbreak{} \(\{E\mathbin{\Vert} C_{2z}\}\),\allowbreak{} \(\{E\mathbin{\Vert} C_{4z}^{+}\}\),\allowbreak{} \(\{E\mathbin{\Vert} C_{4z}^{-}\}\),\allowbreak{} \(\{E\mathbin{\Vert} I\}\),\allowbreak{} \(\{E\mathbin{\Vert} \sigma_{z}\}\),\allowbreak{} \(\{E\mathbin{\Vert} S_{4z}^{-}\}\),\allowbreak{} \(\{E\mathbin{\Vert} S_{4z}^{+}\}\),\allowbreak{} \(\{\Theta\mathbin{\Vert} E\}\),\allowbreak{} \(\{\Theta\mathbin{\Vert} C_{2z}\}\),\allowbreak{} \(\{\Theta\mathbin{\Vert} C_{4z}^{+}\}\),\allowbreak{} \(\{\Theta\mathbin{\Vert} C_{4z}^{-}\}\),\allowbreak{} \(\{\Theta\mathbin{\Vert} I\}\),\allowbreak{} \(\{\Theta\mathbin{\Vert} \sigma_{z}\}\),\allowbreak{} \(\{\Theta\mathbin{\Vert} S_{4z}^{-}\}\),\allowbreak{} \(\{\Theta\mathbin{\Vert} S_{4z}^{+}\}\)\(\bigr\}\)}{
  \MOOJointRow{\{E\mathbin{\Vert} E\}}{(0,0,1)}{0}{0}{(0,0,0)}{(0,0,0)}
  \MOOJointRow{\{C_{2\perp}\Theta\mathbin{\Vert} E\}}{(0,0,-1)}{0}{0}{(0,0,0)}{(0,0,0)}
}
\MOOJointClass{4}{b}{\(G_{b}=\bigl\{\)\(\{E\mathbin{\Vert} E\}\),\allowbreak{} \(\{E\mathbin{\Vert} I\}\),\allowbreak{} \(\{\Theta\mathbin{\Vert} E\}\),\allowbreak{} \(\{\Theta\mathbin{\Vert} I\}\),\allowbreak{} \(\{C_{2\perp}\Theta\mathbin{\Vert} C_{2z}\}\),\allowbreak{} \(\{C_{2\perp}\Theta\mathbin{\Vert} \sigma_{z}\}\),\allowbreak{} \(\{C_{2\perp}\mathbin{\Vert} C_{2z}\}\),\allowbreak{} \(\{C_{2\perp}\mathbin{\Vert} \sigma_{z}\}\)\(\bigr\}\)}{
  \MOOJointRow{\{E\mathbin{\Vert} E\}}{(n_{x},n_{y},0)}{0}{0}{(0,0,0)}{(0,0,0)}
  \MOOJointRow{\{E\mathbin{\Vert} C_{2z}\}}{(-n_{x},-n_{y},0)}{0}{0}{(0,0,0)}{(0,0,0)}
  \MOOJointRow{\{E\mathbin{\Vert} C_{4z}^{+}\}}{(-n_{y},n_{x},0)}{0}{0}{(0,0,0)}{(0,0,0)}
  \MOOJointRow{\{E\mathbin{\Vert} C_{4z}^{-}\}}{(n_{y},-n_{x},0)}{0}{0}{(0,0,0)}{(0,0,0)}
}
\MOOJointClass{8}{c}{\(G_{c}=\bigl\{\)\(\{E\mathbin{\Vert} E\}\),\allowbreak{} \(\{E\mathbin{\Vert} I\}\),\allowbreak{} \(\{\Theta\mathbin{\Vert} E\}\),\allowbreak{} \(\{\Theta\mathbin{\Vert} I\}\)\(\bigr\}\)}{
  \MOOJointRow{\{E\mathbin{\Vert} E\}}{(n_{x},n_{y},n_{z})}{0}{0}{(0,0,0)}{(0,0,0)}
  \MOOJointRow{\{E\mathbin{\Vert} C_{2z}\}}{(-n_{x},-n_{y},n_{z})}{0}{0}{(0,0,0)}{(0,0,0)}
  \MOOJointRow{\{E\mathbin{\Vert} C_{4z}^{+}\}}{(-n_{y},n_{x},n_{z})}{0}{0}{(0,0,0)}{(0,0,0)}
  \MOOJointRow{\{E\mathbin{\Vert} C_{4z}^{-}\}}{(n_{y},-n_{x},n_{z})}{0}{0}{(0,0,0)}{(0,0,0)}
  \MOOJointRow{\{C_{2\perp}\Theta\mathbin{\Vert} E\}}{(-n_{x},-n_{y},-n_{z})}{0}{0}{(0,0,0)}{(0,0,0)}
  \MOOJointRow{\{C_{2\perp}\Theta\mathbin{\Vert} C_{2z}\}}{(n_{x},n_{y},-n_{z})}{0}{0}{(0,0,0)}{(0,0,0)}
  \MOOJointRow{\{C_{2\perp}\Theta\mathbin{\Vert} C_{4z}^{+}\}}{(n_{y},-n_{x},-n_{z})}{0}{0}{(0,0,0)}{(0,0,0)}
  \MOOJointRow{\{C_{2\perp}\Theta\mathbin{\Vert} C_{4z}^{-}\}}{(-n_{y},n_{x},-n_{z})}{0}{0}{(0,0,0)}{(0,0,0)}
}
\MOOJointEndTable

\MOOJointTable{Wyckoff MOOs and tensorial forms for \mbox{\texttt{89.1.1.1.L}}, \mbox{\texttt{90.1.1.1.L}}, \mbox{\texttt{91.1.1.1.L}}, \mbox{\texttt{92.1.1.1.L}}, \mbox{\texttt{93.1.1.1.L}}, \mbox{\texttt{94.1.1.1.L}}, \mbox{\texttt{95.1.1.1.L}}, \mbox{\texttt{96.1.1.1.L}}, \mbox{\texttt{97.1.1.1.L}}, \mbox{\texttt{98.1.1.1.L}}}{tab:magnetic-orientation-052,tab:moo-responses-052}
\MOOJointClass{2}{a}{\(G_{a}=\bigl\{\)\(\{E\mathbin{\Vert} E\}\),\allowbreak{} \(\{E\mathbin{\Vert} C_{2z}\}\),\allowbreak{} \(\{E\mathbin{\Vert} C_{4z}^{+}\}\),\allowbreak{} \(\{E\mathbin{\Vert} C_{4z}^{-}\}\),\allowbreak{} \(\{C_{2\perp}\Theta\mathbin{\Vert} C_{2y}\}\),\allowbreak{} \(\{C_{2\perp}\Theta\mathbin{\Vert} C_{2x}\}\),\allowbreak{} \(\{C_{2\perp}\Theta\mathbin{\Vert} C_{2a}\}\),\allowbreak{} \(\{C_{2\perp}\Theta\mathbin{\Vert} C_{2b}\}\)\(\bigr\}\)}{
  \MOOJointRow{\{E\mathbin{\Vert} E\}}{(0,0,1)}{A}{0}{(0,0,0)}{(0,0,M_{1})}
  \MOOJointRow{\{E\mathbin{\Vert} C_{2y}\}}{(0,0,-1)}{A}{0}{(0,0,0)}{(0,0,-M_{1})}
}
\MOOJointClass{4}{b}{\(G_{b}=\bigl\{\)\(\{E\mathbin{\Vert} E\}\),\allowbreak{} \(\{E\mathbin{\Vert} C_{2y}\}\),\allowbreak{} \(\{C_{2\perp}\Theta\mathbin{\Vert} C_{2z}\}\),\allowbreak{} \(\{C_{2\perp}\Theta\mathbin{\Vert} C_{2x}\}\)\(\bigr\}\)}{
  \MOOJointRow{\{E\mathbin{\Vert} E\}}{(0,1,0)}{A}{0}{(0,0,0)}{(0,M_{1},0)}
  \MOOJointRow{\{E\mathbin{\Vert} C_{2z}\}}{(0,-1,0)}{A}{0}{(0,0,0)}{(0,-M_{1},0)}
  \MOOJointRow{\{E\mathbin{\Vert} C_{4z}^{+}\}}{(-1,0,0)}{A}{0}{(0,0,0)}{(-M_{1},0,0)}
  \MOOJointRow{\{E\mathbin{\Vert} C_{4z}^{-}\}}{(1,0,0)}{A}{0}{(0,0,0)}{(M_{1},0,0)}
}
\MOOJointClass{4}{c}{\(G_{c}=\bigl\{\)\(\{E\mathbin{\Vert} E\}\),\allowbreak{} \(\{E\mathbin{\Vert} C_{2b}\}\),\allowbreak{} \(\{C_{2\perp}\Theta\mathbin{\Vert} C_{2z}\}\),\allowbreak{} \(\{C_{2\perp}\Theta\mathbin{\Vert} C_{2a}\}\)\(\bigr\}\)}{
  \MOOJointRow{\{E\mathbin{\Vert} E\}}{(1,-1,0)}{A}{0}{(0,0,0)}{(-M_{1},M_{1},0)}
  \MOOJointRow{\{E\mathbin{\Vert} C_{2z}\}}{(-1,1,0)}{A}{0}{(0,0,0)}{(M_{1},-M_{1},0)}
  \MOOJointRow{\{E\mathbin{\Vert} C_{4z}^{+}\}}{(1,1,0)}{A}{0}{(0,0,0)}{(-M_{1},-M_{1},0)}
  \MOOJointRow{\{E\mathbin{\Vert} C_{4z}^{-}\}}{(-1,-1,0)}{A}{0}{(0,0,0)}{(M_{1},M_{1},0)}
}
\MOOJointClass{8}{d}{\(G_{d}=\bigl\{\)\(\{E\mathbin{\Vert} E\}\),\allowbreak{} \(\{C_{2\perp}\Theta\mathbin{\Vert} C_{2z}\}\)\(\bigr\}\)}{
  \MOOJointRow{\{E\mathbin{\Vert} E\}}{(n_{x},n_{y},0)}{A}{0}{(0,0,P_{1})}{(M_{2},M_{1},0)}
  \MOOJointRow{\{E\mathbin{\Vert} C_{2z}\}}{(-n_{x},-n_{y},0)}{A}{0}{(0,0,P_{1})}{(-M_{2},-M_{1},0)}
  \MOOJointRow{\{E\mathbin{\Vert} C_{4z}^{+}\}}{(-n_{y},n_{x},0)}{A}{0}{(0,0,P_{1})}{(-M_{1},M_{2},0)}
  \MOOJointRow{\{E\mathbin{\Vert} C_{4z}^{-}\}}{(n_{y},-n_{x},0)}{A}{0}{(0,0,P_{1})}{(M_{1},-M_{2},0)}
  \MOOJointRow{\{E\mathbin{\Vert} C_{2y}\}}{(-n_{x},n_{y},0)}{A}{0}{(0,0,-P_{1})}{(-M_{2},M_{1},0)}
  \MOOJointRow{\{E\mathbin{\Vert} C_{2x}\}}{(n_{x},-n_{y},0)}{A}{0}{(0,0,-P_{1})}{(M_{2},-M_{1},0)}
  \MOOJointRow{\{E\mathbin{\Vert} C_{2a}\}}{(n_{y},n_{x},0)}{A}{0}{(0,0,-P_{1})}{(M_{1},M_{2},0)}
  \MOOJointRow{\{E\mathbin{\Vert} C_{2b}\}}{(-n_{y},-n_{x},0)}{A}{0}{(0,0,-P_{1})}{(-M_{1},-M_{2},0)}
}
\MOOJointClass{8}{e}{\(G_{e}=\bigl\{\)\(\{E\mathbin{\Vert} E\}\),\allowbreak{} \(\{C_{2\perp}\Theta\mathbin{\Vert} C_{2y}\}\)\(\bigr\}\)}{
  \MOOJointRow{\{E\mathbin{\Vert} E\}}{(n_{x},0,n_{z})}{A}{0}{(0,P_{1},0)}{(M_{2},0,M_{1})}
  \MOOJointRow{\{E\mathbin{\Vert} C_{2z}\}}{(-n_{x},0,n_{z})}{A}{0}{(0,-P_{1},0)}{(-M_{2},0,M_{1})}
  \MOOJointRow{\{E\mathbin{\Vert} C_{4z}^{+}\}}{(0,n_{x},n_{z})}{A}{0}{(-P_{1},0,0)}{(0,M_{2},M_{1})}
  \MOOJointRow{\{E\mathbin{\Vert} C_{4z}^{-}\}}{(0,-n_{x},n_{z})}{A}{0}{(P_{1},0,0)}{(0,-M_{2},M_{1})}
  \MOOJointRow{\{E\mathbin{\Vert} C_{2y}\}}{(-n_{x},0,-n_{z})}{A}{0}{(0,P_{1},0)}{(-M_{2},0,-M_{1})}
  \MOOJointRow{\{E\mathbin{\Vert} C_{2x}\}}{(n_{x},0,-n_{z})}{A}{0}{(0,-P_{1},0)}{(M_{2},0,-M_{1})}
  \MOOJointRow{\{E\mathbin{\Vert} C_{2a}\}}{(0,n_{x},-n_{z})}{A}{0}{(P_{1},0,0)}{(0,M_{2},-M_{1})}
  \MOOJointRow{\{E\mathbin{\Vert} C_{2b}\}}{(0,-n_{x},-n_{z})}{A}{0}{(-P_{1},0,0)}{(0,-M_{2},-M_{1})}
}
\MOOJointClass{8}{f}{\(G_{f}=\bigl\{\)\(\{E\mathbin{\Vert} E\}\),\allowbreak{} \(\{C_{2\perp}\Theta\mathbin{\Vert} C_{2b}\}\)\(\bigr\}\)}{
  \MOOJointRow{\{E\mathbin{\Vert} E\}}{(n_{x},n_{x},n_{z})}{A}{0}{(-P_{1},P_{1},0)}{(M_{2},M_{2},M_{1})}
  \MOOJointRow{\{E\mathbin{\Vert} C_{2z}\}}{(-n_{x},-n_{x},n_{z})}{A}{0}{(P_{1},-P_{1},0)}{(-M_{2},-M_{2},M_{1})}
  \MOOJointRow{\{E\mathbin{\Vert} C_{4z}^{+}\}}{(-n_{x},n_{x},n_{z})}{A}{0}{(-P_{1},-P_{1},0)}{(-M_{2},M_{2},M_{1})}
  \MOOJointRow{\{E\mathbin{\Vert} C_{4z}^{-}\}}{(n_{x},-n_{x},n_{z})}{A}{0}{(P_{1},P_{1},0)}{(M_{2},-M_{2},M_{1})}
  \MOOJointRow{\{E\mathbin{\Vert} C_{2y}\}}{(-n_{x},n_{x},-n_{z})}{A}{0}{(P_{1},P_{1},0)}{(-M_{2},M_{2},-M_{1})}
  \MOOJointRow{\{E\mathbin{\Vert} C_{2x}\}}{(n_{x},-n_{x},-n_{z})}{A}{0}{(-P_{1},-P_{1},0)}{(M_{2},-M_{2},-M_{1})}
  \MOOJointRow{\{E\mathbin{\Vert} C_{2a}\}}{(n_{x},n_{x},-n_{z})}{A}{0}{(P_{1},-P_{1},0)}{(M_{2},M_{2},-M_{1})}
  \MOOJointRow{\{E\mathbin{\Vert} C_{2b}\}}{(-n_{x},-n_{x},-n_{z})}{A}{0}{(-P_{1},P_{1},0)}{(-M_{2},-M_{2},-M_{1})}
}
\MOOJointClass{16}{g}{\(G_{g}=\bigl\{\)\(\{E\mathbin{\Vert} E\}\)\(\bigr\}\)}{
  \MOOJointRow{\{E\mathbin{\Vert} E\}}{(n_{x},n_{y},n_{z})}{A}{B}{(P_{3},P_{2},P_{1})}{(M_{3},M_{2},M_{1})}
  \MOOJointRow{\{E\mathbin{\Vert} C_{2z}\}}{(-n_{x},-n_{y},n_{z})}{A}{B}{(-P_{3},-P_{2},P_{1})}{(-M_{3},-M_{2},M_{1})}
  \MOOJointRow{\{E\mathbin{\Vert} C_{4z}^{+}\}}{(-n_{y},n_{x},n_{z})}{A}{B}{(-P_{2},P_{3},P_{1})}{(-M_{2},M_{3},M_{1})}
  \MOOJointRow{\{E\mathbin{\Vert} C_{4z}^{-}\}}{(n_{y},-n_{x},n_{z})}{A}{B}{(P_{2},-P_{3},P_{1})}{(M_{2},-M_{3},M_{1})}
  \MOOJointRow{\{E\mathbin{\Vert} C_{2y}\}}{(-n_{x},n_{y},-n_{z})}{A}{B}{(-P_{3},P_{2},-P_{1})}{(-M_{3},M_{2},-M_{1})}
  \MOOJointRow{\{E\mathbin{\Vert} C_{2x}\}}{(n_{x},-n_{y},-n_{z})}{A}{B}{(P_{3},-P_{2},-P_{1})}{(M_{3},-M_{2},-M_{1})}
  \MOOJointRow{\{E\mathbin{\Vert} C_{2a}\}}{(n_{y},n_{x},-n_{z})}{A}{B}{(P_{2},P_{3},-P_{1})}{(M_{2},M_{3},-M_{1})}
  \MOOJointRow{\{E\mathbin{\Vert} C_{2b}\}}{(-n_{y},-n_{x},-n_{z})}{A}{B}{(-P_{2},-P_{3},-P_{1})}{(-M_{2},-M_{3},-M_{1})}
  \MOOJointRow{\{C_{2\perp}\Theta\mathbin{\Vert} E\}}{(-n_{x},-n_{y},-n_{z})}{A}{-B}{(P_{3},P_{2},P_{1})}{(-M_{3},-M_{2},-M_{1})}
  \MOOJointRow{\{C_{2\perp}\Theta\mathbin{\Vert} C_{2z}\}}{(n_{x},n_{y},-n_{z})}{A}{-B}{(-P_{3},-P_{2},P_{1})}{(M_{3},M_{2},-M_{1})}
  \MOOJointRow{\{C_{2\perp}\Theta\mathbin{\Vert} C_{4z}^{+}\}}{(n_{y},-n_{x},-n_{z})}{A}{-B}{(-P_{2},P_{3},P_{1})}{(M_{2},-M_{3},-M_{1})}
  \MOOJointRow{\{C_{2\perp}\Theta\mathbin{\Vert} C_{4z}^{-}\}}{(-n_{y},n_{x},-n_{z})}{A}{-B}{(P_{2},-P_{3},P_{1})}{(-M_{2},M_{3},-M_{1})}
  \MOOJointRow{\{C_{2\perp}\Theta\mathbin{\Vert} C_{2y}\}}{(n_{x},-n_{y},n_{z})}{A}{-B}{(-P_{3},P_{2},-P_{1})}{(M_{3},-M_{2},M_{1})}
  \MOOJointRow{\{C_{2\perp}\Theta\mathbin{\Vert} C_{2x}\}}{(-n_{x},n_{y},n_{z})}{A}{-B}{(P_{3},-P_{2},-P_{1})}{(-M_{3},M_{2},M_{1})}
  \MOOJointRow{\{C_{2\perp}\Theta\mathbin{\Vert} C_{2a}\}}{(-n_{y},-n_{x},n_{z})}{A}{-B}{(P_{2},P_{3},-P_{1})}{(-M_{2},-M_{3},M_{1})}
  \MOOJointRow{\{C_{2\perp}\Theta\mathbin{\Vert} C_{2b}\}}{(n_{y},n_{x},n_{z})}{A}{-B}{(-P_{2},-P_{3},-P_{1})}{(M_{2},M_{3},M_{1})}
}
\MOOJointEndTable

\MOOJointTable{Wyckoff MOOs and tensorial forms for \mbox{\texttt{89.1.2.1.L}}, \mbox{\texttt{90.1.2.1.L}}, \mbox{\texttt{91.1.2.1.L}}, \mbox{\texttt{92.1.2.1.L}}, \mbox{\texttt{93.1.2.1.L}}, \mbox{\texttt{94.1.2.1.L}}, \mbox{\texttt{95.1.2.1.L}}, \mbox{\texttt{96.1.2.1.L}}, \mbox{\texttt{97.1.2.1.L}}, \mbox{\texttt{98.1.2.1.L}}}{tab:magnetic-orientation-053,tab:moo-responses-053}
\MOOJointClass{2}{a}{\(G_{a}=\bigl\{\)\(\{E\mathbin{\Vert} E\}\),\allowbreak{} \(\{E\mathbin{\Vert} C_{2z}\}\),\allowbreak{} \(\{E\mathbin{\Vert} C_{4z}^{+}\}\),\allowbreak{} \(\{E\mathbin{\Vert} C_{4z}^{-}\}\),\allowbreak{} \(\{C_{2\perp}\mathbin{\Vert} C_{2y}\}\),\allowbreak{} \(\{C_{2\perp}\mathbin{\Vert} C_{2x}\}\),\allowbreak{} \(\{C_{2\perp}\mathbin{\Vert} C_{2a}\}\),\allowbreak{} \(\{C_{2\perp}\mathbin{\Vert} C_{2b}\}\)\(\bigr\}\)}{
  \MOOJointRow{\{E\mathbin{\Vert} E\}}{(0,0,1)}{A}{B}{(0,0,0)}{(0,0,0)}
  \MOOJointRow{\{\Theta\mathbin{\Vert} C_{2y}\}}{(0,0,-1)}{A}{-B}{(0,0,0)}{(0,0,0)}
}
\MOOJointClass{4}{b}{\(G_{b}=\bigl\{\)\(\{E\mathbin{\Vert} E\}\),\allowbreak{} \(\{\Theta\mathbin{\Vert} C_{2y}\}\),\allowbreak{} \(\{C_{2\perp}\Theta\mathbin{\Vert} C_{2z}\}\),\allowbreak{} \(\{C_{2\perp}\mathbin{\Vert} C_{2x}\}\)\(\bigr\}\)}{
  \MOOJointRow{\{E\mathbin{\Vert} E\}}{(0,1,0)}{A}{0}{(0,0,0)}{(M_{1},0,0)}
  \MOOJointRow{\{E\mathbin{\Vert} C_{2z}\}}{(0,-1,0)}{A}{0}{(0,0,0)}{(-M_{1},0,0)}
  \MOOJointRow{\{E\mathbin{\Vert} C_{4z}^{+}\}}{(-1,0,0)}{A}{0}{(0,0,0)}{(0,M_{1},0)}
  \MOOJointRow{\{E\mathbin{\Vert} C_{4z}^{-}\}}{(1,0,0)}{A}{0}{(0,0,0)}{(0,-M_{1},0)}
}
\MOOJointClass{4}{c}{\(G_{c}=\bigl\{\)\(\{E\mathbin{\Vert} E\}\),\allowbreak{} \(\{\Theta\mathbin{\Vert} C_{2b}\}\),\allowbreak{} \(\{C_{2\perp}\Theta\mathbin{\Vert} C_{2z}\}\),\allowbreak{} \(\{C_{2\perp}\mathbin{\Vert} C_{2a}\}\)\(\bigr\}\)}{
  \MOOJointRow{\{E\mathbin{\Vert} E\}}{(1,-1,0)}{A}{0}{(0,0,0)}{(M_{1},M_{1},0)}
  \MOOJointRow{\{E\mathbin{\Vert} C_{2z}\}}{(-1,1,0)}{A}{0}{(0,0,0)}{(-M_{1},-M_{1},0)}
  \MOOJointRow{\{E\mathbin{\Vert} C_{4z}^{+}\}}{(1,1,0)}{A}{0}{(0,0,0)}{(-M_{1},M_{1},0)}
  \MOOJointRow{\{E\mathbin{\Vert} C_{4z}^{-}\}}{(-1,-1,0)}{A}{0}{(0,0,0)}{(M_{1},-M_{1},0)}
}
\MOOJointClass{8}{d}{\(G_{d}=\bigl\{\)\(\{E\mathbin{\Vert} E\}\),\allowbreak{} \(\{C_{2\perp}\Theta\mathbin{\Vert} C_{2z}\}\)\(\bigr\}\)}{
  \MOOJointRow{\{E\mathbin{\Vert} E\}}{(n_{x},n_{y},0)}{A}{0}{(0,0,P_{1})}{(M_{2},M_{1},0)}
  \MOOJointRow{\{E\mathbin{\Vert} C_{2z}\}}{(-n_{x},-n_{y},0)}{A}{0}{(0,0,P_{1})}{(-M_{2},-M_{1},0)}
  \MOOJointRow{\{E\mathbin{\Vert} C_{4z}^{+}\}}{(-n_{y},n_{x},0)}{A}{0}{(0,0,P_{1})}{(-M_{1},M_{2},0)}
  \MOOJointRow{\{E\mathbin{\Vert} C_{4z}^{-}\}}{(n_{y},-n_{x},0)}{A}{0}{(0,0,P_{1})}{(M_{1},-M_{2},0)}
  \MOOJointRow{\{\Theta\mathbin{\Vert} C_{2y}\}}{(-n_{x},n_{y},0)}{A}{0}{(0,0,-P_{1})}{(M_{2},-M_{1},0)}
  \MOOJointRow{\{\Theta\mathbin{\Vert} C_{2x}\}}{(n_{x},-n_{y},0)}{A}{0}{(0,0,-P_{1})}{(-M_{2},M_{1},0)}
  \MOOJointRow{\{\Theta\mathbin{\Vert} C_{2a}\}}{(n_{y},n_{x},0)}{A}{0}{(0,0,-P_{1})}{(-M_{1},-M_{2},0)}
  \MOOJointRow{\{\Theta\mathbin{\Vert} C_{2b}\}}{(-n_{y},-n_{x},0)}{A}{0}{(0,0,-P_{1})}{(M_{1},M_{2},0)}
}
\MOOJointClass{8}{e}{\(G_{e}=\bigl\{\)\(\{E\mathbin{\Vert} E\}\),\allowbreak{} \(\{C_{2\perp}\mathbin{\Vert} C_{2y}\}\)\(\bigr\}\)}{
  \MOOJointRow{\{E\mathbin{\Vert} E\}}{(n_{x},0,n_{z})}{A}{B}{(0,P_{1},0)}{(0,M_{1},0)}
  \MOOJointRow{\{E\mathbin{\Vert} C_{2z}\}}{(-n_{x},0,n_{z})}{A}{B}{(0,-P_{1},0)}{(0,-M_{1},0)}
  \MOOJointRow{\{E\mathbin{\Vert} C_{4z}^{+}\}}{(0,n_{x},n_{z})}{A}{B}{(-P_{1},0,0)}{(-M_{1},0,0)}
  \MOOJointRow{\{E\mathbin{\Vert} C_{4z}^{-}\}}{(0,-n_{x},n_{z})}{A}{B}{(P_{1},0,0)}{(M_{1},0,0)}
  \MOOJointRow{\{\Theta\mathbin{\Vert} C_{2y}\}}{(-n_{x},0,-n_{z})}{A}{-B}{(0,P_{1},0)}{(0,-M_{1},0)}
  \MOOJointRow{\{\Theta\mathbin{\Vert} C_{2x}\}}{(n_{x},0,-n_{z})}{A}{-B}{(0,-P_{1},0)}{(0,M_{1},0)}
  \MOOJointRow{\{\Theta\mathbin{\Vert} C_{2a}\}}{(0,n_{x},-n_{z})}{A}{-B}{(P_{1},0,0)}{(-M_{1},0,0)}
  \MOOJointRow{\{\Theta\mathbin{\Vert} C_{2b}\}}{(0,-n_{x},-n_{z})}{A}{-B}{(-P_{1},0,0)}{(M_{1},0,0)}
}
\MOOJointClass{8}{f}{\(G_{f}=\bigl\{\)\(\{E\mathbin{\Vert} E\}\),\allowbreak{} \(\{C_{2\perp}\mathbin{\Vert} C_{2b}\}\)\(\bigr\}\)}{
  \MOOJointRow{\{E\mathbin{\Vert} E\}}{(n_{x},n_{x},n_{z})}{A}{B}{(-P_{1},P_{1},0)}{(-M_{1},M_{1},0)}
  \MOOJointRow{\{E\mathbin{\Vert} C_{2z}\}}{(-n_{x},-n_{x},n_{z})}{A}{B}{(P_{1},-P_{1},0)}{(M_{1},-M_{1},0)}
  \MOOJointRow{\{E\mathbin{\Vert} C_{4z}^{+}\}}{(-n_{x},n_{x},n_{z})}{A}{B}{(-P_{1},-P_{1},0)}{(-M_{1},-M_{1},0)}
  \MOOJointRow{\{E\mathbin{\Vert} C_{4z}^{-}\}}{(n_{x},-n_{x},n_{z})}{A}{B}{(P_{1},P_{1},0)}{(M_{1},M_{1},0)}
  \MOOJointRow{\{\Theta\mathbin{\Vert} C_{2y}\}}{(-n_{x},n_{x},-n_{z})}{A}{-B}{(P_{1},P_{1},0)}{(-M_{1},-M_{1},0)}
  \MOOJointRow{\{\Theta\mathbin{\Vert} C_{2x}\}}{(n_{x},-n_{x},-n_{z})}{A}{-B}{(-P_{1},-P_{1},0)}{(M_{1},M_{1},0)}
  \MOOJointRow{\{\Theta\mathbin{\Vert} C_{2a}\}}{(n_{x},n_{x},-n_{z})}{A}{-B}{(P_{1},-P_{1},0)}{(-M_{1},M_{1},0)}
  \MOOJointRow{\{\Theta\mathbin{\Vert} C_{2b}\}}{(-n_{x},-n_{x},-n_{z})}{A}{-B}{(-P_{1},P_{1},0)}{(M_{1},-M_{1},0)}
}
\MOOJointClass{16}{g}{\(G_{g}=\bigl\{\)\(\{E\mathbin{\Vert} E\}\)\(\bigr\}\)}{
  \MOOJointRow{\{E\mathbin{\Vert} E\}}{(n_{x},n_{y},n_{z})}{A}{B}{(P_{3},P_{2},P_{1})}{(M_{3},M_{2},M_{1})}
  \MOOJointRow{\{E\mathbin{\Vert} C_{2z}\}}{(-n_{x},-n_{y},n_{z})}{A}{B}{(-P_{3},-P_{2},P_{1})}{(-M_{3},-M_{2},M_{1})}
  \MOOJointRow{\{E\mathbin{\Vert} C_{4z}^{+}\}}{(-n_{y},n_{x},n_{z})}{A}{B}{(-P_{2},P_{3},P_{1})}{(-M_{2},M_{3},M_{1})}
  \MOOJointRow{\{E\mathbin{\Vert} C_{4z}^{-}\}}{(n_{y},-n_{x},n_{z})}{A}{B}{(P_{2},-P_{3},P_{1})}{(M_{2},-M_{3},M_{1})}
  \MOOJointRow{\{\Theta\mathbin{\Vert} C_{2y}\}}{(-n_{x},n_{y},-n_{z})}{A}{-B}{(-P_{3},P_{2},-P_{1})}{(M_{3},-M_{2},M_{1})}
  \MOOJointRow{\{\Theta\mathbin{\Vert} C_{2x}\}}{(n_{x},-n_{y},-n_{z})}{A}{-B}{(P_{3},-P_{2},-P_{1})}{(-M_{3},M_{2},M_{1})}
  \MOOJointRow{\{\Theta\mathbin{\Vert} C_{2a}\}}{(n_{y},n_{x},-n_{z})}{A}{-B}{(P_{2},P_{3},-P_{1})}{(-M_{2},-M_{3},M_{1})}
  \MOOJointRow{\{\Theta\mathbin{\Vert} C_{2b}\}}{(-n_{y},-n_{x},-n_{z})}{A}{-B}{(-P_{2},-P_{3},-P_{1})}{(M_{2},M_{3},M_{1})}
  \MOOJointRow{\{C_{2\perp}\Theta\mathbin{\Vert} E\}}{(-n_{x},-n_{y},-n_{z})}{A}{-B}{(P_{3},P_{2},P_{1})}{(-M_{3},-M_{2},-M_{1})}
  \MOOJointRow{\{C_{2\perp}\Theta\mathbin{\Vert} C_{2z}\}}{(n_{x},n_{y},-n_{z})}{A}{-B}{(-P_{3},-P_{2},P_{1})}{(M_{3},M_{2},-M_{1})}
  \MOOJointRow{\{C_{2\perp}\Theta\mathbin{\Vert} C_{4z}^{+}\}}{(n_{y},-n_{x},-n_{z})}{A}{-B}{(-P_{2},P_{3},P_{1})}{(M_{2},-M_{3},-M_{1})}
  \MOOJointRow{\{C_{2\perp}\Theta\mathbin{\Vert} C_{4z}^{-}\}}{(-n_{y},n_{x},-n_{z})}{A}{-B}{(P_{2},-P_{3},P_{1})}{(-M_{2},M_{3},-M_{1})}
  \MOOJointRow{\{C_{2\perp}\mathbin{\Vert} C_{2y}\}}{(n_{x},-n_{y},n_{z})}{A}{B}{(-P_{3},P_{2},-P_{1})}{(-M_{3},M_{2},-M_{1})}
  \MOOJointRow{\{C_{2\perp}\mathbin{\Vert} C_{2x}\}}{(-n_{x},n_{y},n_{z})}{A}{B}{(P_{3},-P_{2},-P_{1})}{(M_{3},-M_{2},-M_{1})}
  \MOOJointRow{\{C_{2\perp}\mathbin{\Vert} C_{2a}\}}{(-n_{y},-n_{x},n_{z})}{A}{B}{(P_{2},P_{3},-P_{1})}{(M_{2},M_{3},-M_{1})}
  \MOOJointRow{\{C_{2\perp}\mathbin{\Vert} C_{2b}\}}{(n_{y},n_{x},n_{z})}{A}{B}{(-P_{2},-P_{3},-P_{1})}{(-M_{2},-M_{3},-M_{1})}
}
\MOOJointEndTable

\MOOJointTable{Wyckoff MOOs and tensorial forms for \mbox{\texttt{89.1.2.2.L}}, \mbox{\texttt{90.1.2.2.L}}, \mbox{\texttt{91.1.2.2.L}}, \mbox{\texttt{92.1.2.2.L}}, \mbox{\texttt{93.1.2.2.L}}, \mbox{\texttt{94.1.2.2.L}}, \mbox{\texttt{95.1.2.2.L}}, \mbox{\texttt{96.1.2.2.L}}, \mbox{\texttt{97.1.2.3.L}}, \mbox{\texttt{98.1.2.3.L}}}{tab:magnetic-orientation-054,tab:moo-responses-054}
\MOOJointClass{2}{a}{\(G_{a}=\bigl\{\)\(\{E\mathbin{\Vert} E\}\),\allowbreak{} \(\{E\mathbin{\Vert} C_{2z}\}\),\allowbreak{} \(\{\Theta\mathbin{\Vert} C_{4z}^{+}\}\),\allowbreak{} \(\{\Theta\mathbin{\Vert} C_{4z}^{-}\}\),\allowbreak{} \(\{C_{2\perp}\Theta\mathbin{\Vert} C_{2a}\}\),\allowbreak{} \(\{C_{2\perp}\Theta\mathbin{\Vert} C_{2b}\}\),\allowbreak{} \(\{C_{2\perp}\mathbin{\Vert} C_{2y}\}\),\allowbreak{} \(\{C_{2\perp}\mathbin{\Vert} C_{2x}\}\)\(\bigr\}\)}{
  \MOOJointRow{\{E\mathbin{\Vert} E\}}{(0,0,1)}{A}{0}{(0,0,0)}{(0,0,0)}
  \MOOJointRow{\{E\mathbin{\Vert} C_{2a}\}}{(0,0,-1)}{A}{0}{(0,0,0)}{(0,0,0)}
}
\MOOJointClass{4}{b}{\(G_{b}=\bigl\{\)\(\{E\mathbin{\Vert} E\}\),\allowbreak{} \(\{E\mathbin{\Vert} C_{2a}\}\),\allowbreak{} \(\{C_{2\perp}\Theta\mathbin{\Vert} C_{2z}\}\),\allowbreak{} \(\{C_{2\perp}\Theta\mathbin{\Vert} C_{2b}\}\)\(\bigr\}\)}{
  \MOOJointRow{\{E\mathbin{\Vert} E\}}{(1,1,0)}{A}{0}{(0,0,0)}{(M_{1},M_{1},0)}
  \MOOJointRow{\{E\mathbin{\Vert} C_{2z}\}}{(-1,-1,0)}{A}{0}{(0,0,0)}{(-M_{1},-M_{1},0)}
  \MOOJointRow{\{\Theta\mathbin{\Vert} C_{4z}^{+}\}}{(-1,1,0)}{A}{0}{(0,0,0)}{(M_{1},-M_{1},0)}
  \MOOJointRow{\{\Theta\mathbin{\Vert} C_{4z}^{-}\}}{(1,-1,0)}{A}{0}{(0,0,0)}{(-M_{1},M_{1},0)}
}
\MOOJointClass{4}{c}{\(G_{c}=\bigl\{\)\(\{E\mathbin{\Vert} E\}\),\allowbreak{} \(\{\Theta\mathbin{\Vert} C_{2y}\}\),\allowbreak{} \(\{C_{2\perp}\Theta\mathbin{\Vert} C_{2z}\}\),\allowbreak{} \(\{C_{2\perp}\mathbin{\Vert} C_{2x}\}\)\(\bigr\}\)}{
  \MOOJointRow{\{E\mathbin{\Vert} E\}}{(0,1,0)}{A}{0}{(0,0,0)}{(M_{1},0,0)}
  \MOOJointRow{\{E\mathbin{\Vert} C_{2z}\}}{(0,-1,0)}{A}{0}{(0,0,0)}{(-M_{1},0,0)}
  \MOOJointRow{\{E\mathbin{\Vert} C_{2a}\}}{(1,0,0)}{A}{0}{(0,0,0)}{(0,M_{1},0)}
  \MOOJointRow{\{E\mathbin{\Vert} C_{2b}\}}{(-1,0,0)}{A}{0}{(0,0,0)}{(0,-M_{1},0)}
}
\MOOJointClass{8}{d}{\(G_{d}=\bigl\{\)\(\{E\mathbin{\Vert} E\}\),\allowbreak{} \(\{C_{2\perp}\Theta\mathbin{\Vert} C_{2z}\}\)\(\bigr\}\)}{
  \MOOJointRow{\{E\mathbin{\Vert} E\}}{(n_{x},n_{y},0)}{A}{0}{(0,0,P_{1})}{(M_{2},M_{1},0)}
  \MOOJointRow{\{E\mathbin{\Vert} C_{2z}\}}{(-n_{x},-n_{y},0)}{A}{0}{(0,0,P_{1})}{(-M_{2},-M_{1},0)}
  \MOOJointRow{\{E\mathbin{\Vert} C_{2a}\}}{(n_{y},n_{x},0)}{A}{0}{(0,0,-P_{1})}{(M_{1},M_{2},0)}
  \MOOJointRow{\{E\mathbin{\Vert} C_{2b}\}}{(-n_{y},-n_{x},0)}{A}{0}{(0,0,-P_{1})}{(-M_{1},-M_{2},0)}
  \MOOJointRow{\{\Theta\mathbin{\Vert} C_{4z}^{+}\}}{(-n_{y},n_{x},0)}{A}{0}{(0,0,P_{1})}{(M_{1},-M_{2},0)}
  \MOOJointRow{\{\Theta\mathbin{\Vert} C_{4z}^{-}\}}{(n_{y},-n_{x},0)}{A}{0}{(0,0,P_{1})}{(-M_{1},M_{2},0)}
  \MOOJointRow{\{\Theta\mathbin{\Vert} C_{2y}\}}{(-n_{x},n_{y},0)}{A}{0}{(0,0,-P_{1})}{(M_{2},-M_{1},0)}
  \MOOJointRow{\{\Theta\mathbin{\Vert} C_{2x}\}}{(n_{x},-n_{y},0)}{A}{0}{(0,0,-P_{1})}{(-M_{2},M_{1},0)}
}
\MOOJointClass{8}{e}{\(G_{e}=\bigl\{\)\(\{E\mathbin{\Vert} E\}\),\allowbreak{} \(\{C_{2\perp}\Theta\mathbin{\Vert} C_{2a}\}\)\(\bigr\}\)}{
  \MOOJointRow{\{E\mathbin{\Vert} E\}}{(n_{x},-n_{x},n_{z})}{A}{0}{(P_{1},P_{1},0)}{(-M_{2},M_{2},M_{1})}
  \MOOJointRow{\{E\mathbin{\Vert} C_{2z}\}}{(-n_{x},n_{x},n_{z})}{A}{0}{(-P_{1},-P_{1},0)}{(M_{2},-M_{2},M_{1})}
  \MOOJointRow{\{E\mathbin{\Vert} C_{2a}\}}{(-n_{x},n_{x},-n_{z})}{A}{0}{(P_{1},P_{1},0)}{(M_{2},-M_{2},-M_{1})}
  \MOOJointRow{\{E\mathbin{\Vert} C_{2b}\}}{(n_{x},-n_{x},-n_{z})}{A}{0}{(-P_{1},-P_{1},0)}{(-M_{2},M_{2},-M_{1})}
  \MOOJointRow{\{\Theta\mathbin{\Vert} C_{4z}^{+}\}}{(n_{x},n_{x},n_{z})}{A}{0}{(-P_{1},P_{1},0)}{(M_{2},M_{2},-M_{1})}
  \MOOJointRow{\{\Theta\mathbin{\Vert} C_{4z}^{-}\}}{(-n_{x},-n_{x},n_{z})}{A}{0}{(P_{1},-P_{1},0)}{(-M_{2},-M_{2},-M_{1})}
  \MOOJointRow{\{\Theta\mathbin{\Vert} C_{2y}\}}{(-n_{x},-n_{x},-n_{z})}{A}{0}{(-P_{1},P_{1},0)}{(-M_{2},-M_{2},M_{1})}
  \MOOJointRow{\{\Theta\mathbin{\Vert} C_{2x}\}}{(n_{x},n_{x},-n_{z})}{A}{0}{(P_{1},-P_{1},0)}{(M_{2},M_{2},M_{1})}
}
\MOOJointClass{8}{f}{\(G_{f}=\bigl\{\)\(\{E\mathbin{\Vert} E\}\),\allowbreak{} \(\{C_{2\perp}\mathbin{\Vert} C_{2y}\}\)\(\bigr\}\)}{
  \MOOJointRow{\{E\mathbin{\Vert} E\}}{(n_{x},0,n_{z})}{A}{B}{(0,P_{1},0)}{(0,M_{1},0)}
  \MOOJointRow{\{E\mathbin{\Vert} C_{2z}\}}{(-n_{x},0,n_{z})}{A}{B}{(0,-P_{1},0)}{(0,-M_{1},0)}
  \MOOJointRow{\{E\mathbin{\Vert} C_{2a}\}}{(0,n_{x},-n_{z})}{A}{B}{(P_{1},0,0)}{(M_{1},0,0)}
  \MOOJointRow{\{E\mathbin{\Vert} C_{2b}\}}{(0,-n_{x},-n_{z})}{A}{B}{(-P_{1},0,0)}{(-M_{1},0,0)}
  \MOOJointRow{\{\Theta\mathbin{\Vert} C_{4z}^{+}\}}{(0,n_{x},n_{z})}{A}{-B}{(-P_{1},0,0)}{(M_{1},0,0)}
  \MOOJointRow{\{\Theta\mathbin{\Vert} C_{4z}^{-}\}}{(0,-n_{x},n_{z})}{A}{-B}{(P_{1},0,0)}{(-M_{1},0,0)}
  \MOOJointRow{\{\Theta\mathbin{\Vert} C_{2y}\}}{(-n_{x},0,-n_{z})}{A}{-B}{(0,P_{1},0)}{(0,-M_{1},0)}
  \MOOJointRow{\{\Theta\mathbin{\Vert} C_{2x}\}}{(n_{x},0,-n_{z})}{A}{-B}{(0,-P_{1},0)}{(0,M_{1},0)}
}
\MOOJointClass{16}{g}{\(G_{g}=\bigl\{\)\(\{E\mathbin{\Vert} E\}\)\(\bigr\}\)}{
  \MOOJointRow{\{E\mathbin{\Vert} E\}}{(n_{x},n_{y},n_{z})}{A}{B}{(P_{3},P_{2},P_{1})}{(M_{3},M_{2},M_{1})}
  \MOOJointRow{\{E\mathbin{\Vert} C_{2z}\}}{(-n_{x},-n_{y},n_{z})}{A}{B}{(-P_{3},-P_{2},P_{1})}{(-M_{3},-M_{2},M_{1})}
  \MOOJointRow{\{E\mathbin{\Vert} C_{2a}\}}{(n_{y},n_{x},-n_{z})}{A}{B}{(P_{2},P_{3},-P_{1})}{(M_{2},M_{3},-M_{1})}
  \MOOJointRow{\{E\mathbin{\Vert} C_{2b}\}}{(-n_{y},-n_{x},-n_{z})}{A}{B}{(-P_{2},-P_{3},-P_{1})}{(-M_{2},-M_{3},-M_{1})}
  \MOOJointRow{\{\Theta\mathbin{\Vert} C_{4z}^{+}\}}{(-n_{y},n_{x},n_{z})}{A}{-B}{(-P_{2},P_{3},P_{1})}{(M_{2},-M_{3},-M_{1})}
  \MOOJointRow{\{\Theta\mathbin{\Vert} C_{4z}^{-}\}}{(n_{y},-n_{x},n_{z})}{A}{-B}{(P_{2},-P_{3},P_{1})}{(-M_{2},M_{3},-M_{1})}
  \MOOJointRow{\{\Theta\mathbin{\Vert} C_{2y}\}}{(-n_{x},n_{y},-n_{z})}{A}{-B}{(-P_{3},P_{2},-P_{1})}{(M_{3},-M_{2},M_{1})}
  \MOOJointRow{\{\Theta\mathbin{\Vert} C_{2x}\}}{(n_{x},-n_{y},-n_{z})}{A}{-B}{(P_{3},-P_{2},-P_{1})}{(-M_{3},M_{2},M_{1})}
  \MOOJointRow{\{C_{2\perp}\Theta\mathbin{\Vert} E\}}{(-n_{x},-n_{y},-n_{z})}{A}{-B}{(P_{3},P_{2},P_{1})}{(-M_{3},-M_{2},-M_{1})}
  \MOOJointRow{\{C_{2\perp}\Theta\mathbin{\Vert} C_{2z}\}}{(n_{x},n_{y},-n_{z})}{A}{-B}{(-P_{3},-P_{2},P_{1})}{(M_{3},M_{2},-M_{1})}
  \MOOJointRow{\{C_{2\perp}\Theta\mathbin{\Vert} C_{2a}\}}{(-n_{y},-n_{x},n_{z})}{A}{-B}{(P_{2},P_{3},-P_{1})}{(-M_{2},-M_{3},M_{1})}
  \MOOJointRow{\{C_{2\perp}\Theta\mathbin{\Vert} C_{2b}\}}{(n_{y},n_{x},n_{z})}{A}{-B}{(-P_{2},-P_{3},-P_{1})}{(M_{2},M_{3},M_{1})}
  \MOOJointRow{\{C_{2\perp}\mathbin{\Vert} C_{4z}^{+}\}}{(n_{y},-n_{x},-n_{z})}{A}{B}{(-P_{2},P_{3},P_{1})}{(-M_{2},M_{3},M_{1})}
  \MOOJointRow{\{C_{2\perp}\mathbin{\Vert} C_{4z}^{-}\}}{(-n_{y},n_{x},-n_{z})}{A}{B}{(P_{2},-P_{3},P_{1})}{(M_{2},-M_{3},M_{1})}
  \MOOJointRow{\{C_{2\perp}\mathbin{\Vert} C_{2y}\}}{(n_{x},-n_{y},n_{z})}{A}{B}{(-P_{3},P_{2},-P_{1})}{(-M_{3},M_{2},-M_{1})}
  \MOOJointRow{\{C_{2\perp}\mathbin{\Vert} C_{2x}\}}{(-n_{x},n_{y},n_{z})}{A}{B}{(P_{3},-P_{2},-P_{1})}{(M_{3},-M_{2},-M_{1})}
}
\MOOJointEndTable

\MOOJointTable{Wyckoff MOOs and tensorial forms for \mbox{\texttt{89.1.2.3.L}}, \mbox{\texttt{90.1.2.3.L}}, \mbox{\texttt{91.1.2.3.L}}, \mbox{\texttt{92.1.2.3.L}}, \mbox{\texttt{93.1.2.3.L}}, \mbox{\texttt{94.1.2.3.L}}, \mbox{\texttt{95.1.2.3.L}}, \mbox{\texttt{96.1.2.3.L}}, \mbox{\texttt{97.1.2.2.L}}, \mbox{\texttt{98.1.2.2.L}}}{tab:magnetic-orientation-055,tab:moo-responses-055}
\MOOJointClass{2}{a}{\(G_{a}=\bigl\{\)\(\{E\mathbin{\Vert} E\}\),\allowbreak{} \(\{E\mathbin{\Vert} C_{2z}\}\),\allowbreak{} \(\{\Theta\mathbin{\Vert} C_{4z}^{+}\}\),\allowbreak{} \(\{\Theta\mathbin{\Vert} C_{4z}^{-}\}\),\allowbreak{} \(\{C_{2\perp}\Theta\mathbin{\Vert} C_{2y}\}\),\allowbreak{} \(\{C_{2\perp}\Theta\mathbin{\Vert} C_{2x}\}\),\allowbreak{} \(\{C_{2\perp}\mathbin{\Vert} C_{2b}\}\),\allowbreak{} \(\{C_{2\perp}\mathbin{\Vert} C_{2a}\}\)\(\bigr\}\)}{
  \MOOJointRow{\{E\mathbin{\Vert} E\}}{(0,0,1)}{A}{0}{(0,0,0)}{(0,0,0)}
  \MOOJointRow{\{E\mathbin{\Vert} C_{2y}\}}{(0,0,-1)}{A}{0}{(0,0,0)}{(0,0,0)}
}
\MOOJointClass{4}{b}{\(G_{b}=\bigl\{\)\(\{E\mathbin{\Vert} E\}\),\allowbreak{} \(\{E\mathbin{\Vert} C_{2y}\}\),\allowbreak{} \(\{C_{2\perp}\Theta\mathbin{\Vert} C_{2z}\}\),\allowbreak{} \(\{C_{2\perp}\Theta\mathbin{\Vert} C_{2x}\}\)\(\bigr\}\)}{
  \MOOJointRow{\{E\mathbin{\Vert} E\}}{(0,1,0)}{A}{0}{(0,0,0)}{(0,M_{1},0)}
  \MOOJointRow{\{E\mathbin{\Vert} C_{2z}\}}{(0,-1,0)}{A}{0}{(0,0,0)}{(0,-M_{1},0)}
  \MOOJointRow{\{\Theta\mathbin{\Vert} C_{4z}^{+}\}}{(-1,0,0)}{A}{0}{(0,0,0)}{(M_{1},0,0)}
  \MOOJointRow{\{\Theta\mathbin{\Vert} C_{4z}^{-}\}}{(1,0,0)}{A}{0}{(0,0,0)}{(-M_{1},0,0)}
}
\MOOJointClass{4}{c}{\(G_{c}=\bigl\{\)\(\{E\mathbin{\Vert} E\}\),\allowbreak{} \(\{\Theta\mathbin{\Vert} C_{2b}\}\),\allowbreak{} \(\{C_{2\perp}\Theta\mathbin{\Vert} C_{2z}\}\),\allowbreak{} \(\{C_{2\perp}\mathbin{\Vert} C_{2a}\}\)\(\bigr\}\)}{
  \MOOJointRow{\{E\mathbin{\Vert} E\}}{(1,-1,0)}{A}{0}{(0,0,0)}{(M_{1},M_{1},0)}
  \MOOJointRow{\{E\mathbin{\Vert} C_{2z}\}}{(-1,1,0)}{A}{0}{(0,0,0)}{(-M_{1},-M_{1},0)}
  \MOOJointRow{\{E\mathbin{\Vert} C_{2y}\}}{(-1,-1,0)}{A}{0}{(0,0,0)}{(-M_{1},M_{1},0)}
  \MOOJointRow{\{E\mathbin{\Vert} C_{2x}\}}{(1,1,0)}{A}{0}{(0,0,0)}{(M_{1},-M_{1},0)}
}
\MOOJointClass{8}{d}{\(G_{d}=\bigl\{\)\(\{E\mathbin{\Vert} E\}\),\allowbreak{} \(\{C_{2\perp}\Theta\mathbin{\Vert} C_{2z}\}\)\(\bigr\}\)}{
  \MOOJointRow{\{E\mathbin{\Vert} E\}}{(n_{x},n_{y},0)}{A}{0}{(0,0,P_{1})}{(M_{2},M_{1},0)}
  \MOOJointRow{\{E\mathbin{\Vert} C_{2z}\}}{(-n_{x},-n_{y},0)}{A}{0}{(0,0,P_{1})}{(-M_{2},-M_{1},0)}
  \MOOJointRow{\{E\mathbin{\Vert} C_{2y}\}}{(-n_{x},n_{y},0)}{A}{0}{(0,0,-P_{1})}{(-M_{2},M_{1},0)}
  \MOOJointRow{\{E\mathbin{\Vert} C_{2x}\}}{(n_{x},-n_{y},0)}{A}{0}{(0,0,-P_{1})}{(M_{2},-M_{1},0)}
  \MOOJointRow{\{\Theta\mathbin{\Vert} C_{4z}^{+}\}}{(-n_{y},n_{x},0)}{A}{0}{(0,0,P_{1})}{(M_{1},-M_{2},0)}
  \MOOJointRow{\{\Theta\mathbin{\Vert} C_{4z}^{-}\}}{(n_{y},-n_{x},0)}{A}{0}{(0,0,P_{1})}{(-M_{1},M_{2},0)}
  \MOOJointRow{\{\Theta\mathbin{\Vert} C_{2b}\}}{(-n_{y},-n_{x},0)}{A}{0}{(0,0,-P_{1})}{(M_{1},M_{2},0)}
  \MOOJointRow{\{\Theta\mathbin{\Vert} C_{2a}\}}{(n_{y},n_{x},0)}{A}{0}{(0,0,-P_{1})}{(-M_{1},-M_{2},0)}
}
\MOOJointClass{8}{e}{\(G_{e}=\bigl\{\)\(\{E\mathbin{\Vert} E\}\),\allowbreak{} \(\{C_{2\perp}\Theta\mathbin{\Vert} C_{2y}\}\)\(\bigr\}\)}{
  \MOOJointRow{\{E\mathbin{\Vert} E\}}{(n_{x},0,n_{z})}{A}{0}{(0,P_{1},0)}{(M_{2},0,M_{1})}
  \MOOJointRow{\{E\mathbin{\Vert} C_{2z}\}}{(-n_{x},0,n_{z})}{A}{0}{(0,-P_{1},0)}{(-M_{2},0,M_{1})}
  \MOOJointRow{\{E\mathbin{\Vert} C_{2y}\}}{(-n_{x},0,-n_{z})}{A}{0}{(0,P_{1},0)}{(-M_{2},0,-M_{1})}
  \MOOJointRow{\{E\mathbin{\Vert} C_{2x}\}}{(n_{x},0,-n_{z})}{A}{0}{(0,-P_{1},0)}{(M_{2},0,-M_{1})}
  \MOOJointRow{\{\Theta\mathbin{\Vert} C_{4z}^{+}\}}{(0,n_{x},n_{z})}{A}{0}{(-P_{1},0,0)}{(0,-M_{2},-M_{1})}
  \MOOJointRow{\{\Theta\mathbin{\Vert} C_{4z}^{-}\}}{(0,-n_{x},n_{z})}{A}{0}{(P_{1},0,0)}{(0,M_{2},-M_{1})}
  \MOOJointRow{\{\Theta\mathbin{\Vert} C_{2b}\}}{(0,-n_{x},-n_{z})}{A}{0}{(-P_{1},0,0)}{(0,M_{2},M_{1})}
  \MOOJointRow{\{\Theta\mathbin{\Vert} C_{2a}\}}{(0,n_{x},-n_{z})}{A}{0}{(P_{1},0,0)}{(0,-M_{2},M_{1})}
}
\MOOJointClass{8}{f}{\(G_{f}=\bigl\{\)\(\{E\mathbin{\Vert} E\}\),\allowbreak{} \(\{C_{2\perp}\mathbin{\Vert} C_{2b}\}\)\(\bigr\}\)}{
  \MOOJointRow{\{E\mathbin{\Vert} E\}}{(n_{x},n_{x},n_{z})}{A}{B}{(-P_{1},P_{1},0)}{(-M_{1},M_{1},0)}
  \MOOJointRow{\{E\mathbin{\Vert} C_{2z}\}}{(-n_{x},-n_{x},n_{z})}{A}{B}{(P_{1},-P_{1},0)}{(M_{1},-M_{1},0)}
  \MOOJointRow{\{E\mathbin{\Vert} C_{2y}\}}{(-n_{x},n_{x},-n_{z})}{A}{B}{(P_{1},P_{1},0)}{(M_{1},M_{1},0)}
  \MOOJointRow{\{E\mathbin{\Vert} C_{2x}\}}{(n_{x},-n_{x},-n_{z})}{A}{B}{(-P_{1},-P_{1},0)}{(-M_{1},-M_{1},0)}
  \MOOJointRow{\{\Theta\mathbin{\Vert} C_{4z}^{+}\}}{(-n_{x},n_{x},n_{z})}{A}{-B}{(-P_{1},-P_{1},0)}{(M_{1},M_{1},0)}
  \MOOJointRow{\{\Theta\mathbin{\Vert} C_{4z}^{-}\}}{(n_{x},-n_{x},n_{z})}{A}{-B}{(P_{1},P_{1},0)}{(-M_{1},-M_{1},0)}
  \MOOJointRow{\{\Theta\mathbin{\Vert} C_{2b}\}}{(-n_{x},-n_{x},-n_{z})}{A}{-B}{(-P_{1},P_{1},0)}{(M_{1},-M_{1},0)}
  \MOOJointRow{\{\Theta\mathbin{\Vert} C_{2a}\}}{(n_{x},n_{x},-n_{z})}{A}{-B}{(P_{1},-P_{1},0)}{(-M_{1},M_{1},0)}
}
\MOOJointClass{16}{g}{\(G_{g}=\bigl\{\)\(\{E\mathbin{\Vert} E\}\)\(\bigr\}\)}{
  \MOOJointRow{\{E\mathbin{\Vert} E\}}{(n_{x},n_{y},n_{z})}{A}{B}{(P_{3},P_{2},P_{1})}{(M_{3},M_{2},M_{1})}
  \MOOJointRow{\{E\mathbin{\Vert} C_{2z}\}}{(-n_{x},-n_{y},n_{z})}{A}{B}{(-P_{3},-P_{2},P_{1})}{(-M_{3},-M_{2},M_{1})}
  \MOOJointRow{\{E\mathbin{\Vert} C_{2y}\}}{(-n_{x},n_{y},-n_{z})}{A}{B}{(-P_{3},P_{2},-P_{1})}{(-M_{3},M_{2},-M_{1})}
  \MOOJointRow{\{E\mathbin{\Vert} C_{2x}\}}{(n_{x},-n_{y},-n_{z})}{A}{B}{(P_{3},-P_{2},-P_{1})}{(M_{3},-M_{2},-M_{1})}
  \MOOJointRow{\{\Theta\mathbin{\Vert} C_{4z}^{+}\}}{(-n_{y},n_{x},n_{z})}{A}{-B}{(-P_{2},P_{3},P_{1})}{(M_{2},-M_{3},-M_{1})}
  \MOOJointRow{\{\Theta\mathbin{\Vert} C_{4z}^{-}\}}{(n_{y},-n_{x},n_{z})}{A}{-B}{(P_{2},-P_{3},P_{1})}{(-M_{2},M_{3},-M_{1})}
  \MOOJointRow{\{\Theta\mathbin{\Vert} C_{2b}\}}{(-n_{y},-n_{x},-n_{z})}{A}{-B}{(-P_{2},-P_{3},-P_{1})}{(M_{2},M_{3},M_{1})}
  \MOOJointRow{\{\Theta\mathbin{\Vert} C_{2a}\}}{(n_{y},n_{x},-n_{z})}{A}{-B}{(P_{2},P_{3},-P_{1})}{(-M_{2},-M_{3},M_{1})}
  \MOOJointRow{\{C_{2\perp}\Theta\mathbin{\Vert} E\}}{(-n_{x},-n_{y},-n_{z})}{A}{-B}{(P_{3},P_{2},P_{1})}{(-M_{3},-M_{2},-M_{1})}
  \MOOJointRow{\{C_{2\perp}\Theta\mathbin{\Vert} C_{2z}\}}{(n_{x},n_{y},-n_{z})}{A}{-B}{(-P_{3},-P_{2},P_{1})}{(M_{3},M_{2},-M_{1})}
  \MOOJointRow{\{C_{2\perp}\Theta\mathbin{\Vert} C_{2y}\}}{(n_{x},-n_{y},n_{z})}{A}{-B}{(-P_{3},P_{2},-P_{1})}{(M_{3},-M_{2},M_{1})}
  \MOOJointRow{\{C_{2\perp}\Theta\mathbin{\Vert} C_{2x}\}}{(-n_{x},n_{y},n_{z})}{A}{-B}{(P_{3},-P_{2},-P_{1})}{(-M_{3},M_{2},M_{1})}
  \MOOJointRow{\{C_{2\perp}\mathbin{\Vert} C_{4z}^{+}\}}{(n_{y},-n_{x},-n_{z})}{A}{B}{(-P_{2},P_{3},P_{1})}{(-M_{2},M_{3},M_{1})}
  \MOOJointRow{\{C_{2\perp}\mathbin{\Vert} C_{4z}^{-}\}}{(-n_{y},n_{x},-n_{z})}{A}{B}{(P_{2},-P_{3},P_{1})}{(M_{2},-M_{3},M_{1})}
  \MOOJointRow{\{C_{2\perp}\mathbin{\Vert} C_{2b}\}}{(n_{y},n_{x},n_{z})}{A}{B}{(-P_{2},-P_{3},-P_{1})}{(-M_{2},-M_{3},-M_{1})}
  \MOOJointRow{\{C_{2\perp}\mathbin{\Vert} C_{2a}\}}{(-n_{y},-n_{x},n_{z})}{A}{B}{(P_{2},P_{3},-P_{1})}{(M_{2},M_{3},-M_{1})}
}
\MOOJointEndTable

\MOOJointTable{Wyckoff MOOs and tensorial forms for \mbox{\texttt{89.2.1.1.L}}, \mbox{\texttt{89.2.1.2.L}}, \mbox{\texttt{89.2.1.3.L}}, \mbox{\texttt{89.2.1.4.L}}, \mbox{\texttt{89.2.1.5.L}}, \mbox{\texttt{90.2.1.1.L}}, \mbox{\texttt{90.2.1.2.L}}, \mbox{\texttt{91.2.1.1.L}}, \mbox{\texttt{91.2.1.2.L}}, \mbox{\texttt{93.2.1.1.L}}, \mbox{\texttt{93.2.1.2.L}}, \mbox{\texttt{93.2.1.3.L}}, \mbox{\texttt{93.2.1.4.L}}, \mbox{\texttt{93.2.1.5.L}}, \mbox{\texttt{94.2.1.1.L}}, \mbox{\texttt{94.2.1.2.L}}, \mbox{\texttt{95.2.1.1.L}}, \mbox{\texttt{95.2.1.2.L}}, \mbox{\texttt{97.2.1.1.L}}, \mbox{\texttt{97.2.1.2.L}}, \mbox{\texttt{97.2.1.3.L}}, \mbox{\texttt{97.2.1.4.L}}, \mbox{\texttt{98.2.1.1.L}}, \mbox{\texttt{98.2.1.2.L}}, \mbox{\texttt{98.2.1.3.L}}, \mbox{\texttt{98.2.1.4.L}}}{tab:magnetic-orientation-056,tab:moo-responses-056}
\MOOJointClass{2}{a}{\(G_{a}=\bigl\{\)\(\{E\mathbin{\Vert} E\}\),\allowbreak{} \(\{E\mathbin{\Vert} C_{2z}\}\),\allowbreak{} \(\{E\mathbin{\Vert} C_{4z}^{+}\}\),\allowbreak{} \(\{E\mathbin{\Vert} C_{4z}^{-}\}\),\allowbreak{} \(\{\Theta\mathbin{\Vert} E\}\),\allowbreak{} \(\{\Theta\mathbin{\Vert} C_{2z}\}\),\allowbreak{} \(\{\Theta\mathbin{\Vert} C_{4z}^{+}\}\),\allowbreak{} \(\{\Theta\mathbin{\Vert} C_{4z}^{-}\}\),\allowbreak{} \(\{C_{2\perp}\Theta\mathbin{\Vert} C_{2y}\}\),\allowbreak{} \(\{C_{2\perp}\Theta\mathbin{\Vert} C_{2x}\}\),\allowbreak{} \(\{C_{2\perp}\Theta\mathbin{\Vert} C_{2a}\}\),\allowbreak{} \(\{C_{2\perp}\Theta\mathbin{\Vert} C_{2b}\}\),\allowbreak{} \(\{C_{2\perp}\mathbin{\Vert} C_{2y}\}\),\allowbreak{} \(\{C_{2\perp}\mathbin{\Vert} C_{2x}\}\),\allowbreak{} \(\{C_{2\perp}\mathbin{\Vert} C_{2a}\}\),\allowbreak{} \(\{C_{2\perp}\mathbin{\Vert} C_{2b}\}\)\(\bigr\}\)}{
  \MOOJointRow{\{E\mathbin{\Vert} E\}}{(0,0,1)}{A}{0}{(0,0,0)}{(0,0,0)}
  \MOOJointRow{\{E\mathbin{\Vert} C_{2y}\}}{(0,0,-1)}{A}{0}{(0,0,0)}{(0,0,0)}
}
\MOOJointClass{4}{b}{\(G_{b}=\bigl\{\)\(\{E\mathbin{\Vert} E\}\),\allowbreak{} \(\{E\mathbin{\Vert} C_{2y}\}\),\allowbreak{} \(\{\Theta\mathbin{\Vert} E\}\),\allowbreak{} \(\{\Theta\mathbin{\Vert} C_{2y}\}\),\allowbreak{} \(\{C_{2\perp}\Theta\mathbin{\Vert} C_{2z}\}\),\allowbreak{} \(\{C_{2\perp}\Theta\mathbin{\Vert} C_{2x}\}\),\allowbreak{} \(\{C_{2\perp}\mathbin{\Vert} C_{2z}\}\),\allowbreak{} \(\{C_{2\perp}\mathbin{\Vert} C_{2x}\}\)\(\bigr\}\)}{
  \MOOJointRow{\{E\mathbin{\Vert} E\}}{(0,1,0)}{A}{0}{(0,0,0)}{(0,0,0)}
  \MOOJointRow{\{E\mathbin{\Vert} C_{2z}\}}{(0,-1,0)}{A}{0}{(0,0,0)}{(0,0,0)}
  \MOOJointRow{\{E\mathbin{\Vert} C_{4z}^{+}\}}{(-1,0,0)}{A}{0}{(0,0,0)}{(0,0,0)}
  \MOOJointRow{\{E\mathbin{\Vert} C_{4z}^{-}\}}{(1,0,0)}{A}{0}{(0,0,0)}{(0,0,0)}
}
\MOOJointClass{4}{c}{\(G_{c}=\bigl\{\)\(\{E\mathbin{\Vert} E\}\),\allowbreak{} \(\{E\mathbin{\Vert} C_{2b}\}\),\allowbreak{} \(\{\Theta\mathbin{\Vert} E\}\),\allowbreak{} \(\{\Theta\mathbin{\Vert} C_{2b}\}\),\allowbreak{} \(\{C_{2\perp}\Theta\mathbin{\Vert} C_{2z}\}\),\allowbreak{} \(\{C_{2\perp}\Theta\mathbin{\Vert} C_{2a}\}\),\allowbreak{} \(\{C_{2\perp}\mathbin{\Vert} C_{2z}\}\),\allowbreak{} \(\{C_{2\perp}\mathbin{\Vert} C_{2a}\}\)\(\bigr\}\)}{
  \MOOJointRow{\{E\mathbin{\Vert} E\}}{(1,-1,0)}{A}{0}{(0,0,0)}{(0,0,0)}
  \MOOJointRow{\{E\mathbin{\Vert} C_{2z}\}}{(-1,1,0)}{A}{0}{(0,0,0)}{(0,0,0)}
  \MOOJointRow{\{E\mathbin{\Vert} C_{4z}^{+}\}}{(1,1,0)}{A}{0}{(0,0,0)}{(0,0,0)}
  \MOOJointRow{\{E\mathbin{\Vert} C_{4z}^{-}\}}{(-1,-1,0)}{A}{0}{(0,0,0)}{(0,0,0)}
}
\MOOJointClass{8}{d}{\(G_{d}=\bigl\{\)\(\{E\mathbin{\Vert} E\}\),\allowbreak{} \(\{\Theta\mathbin{\Vert} E\}\),\allowbreak{} \(\{C_{2\perp}\Theta\mathbin{\Vert} C_{2z}\}\),\allowbreak{} \(\{C_{2\perp}\mathbin{\Vert} C_{2z}\}\)\(\bigr\}\)}{
  \MOOJointRow{\{E\mathbin{\Vert} E\}}{(n_{x},n_{y},0)}{A}{0}{(0,0,P_{1})}{(0,0,0)}
  \MOOJointRow{\{E\mathbin{\Vert} C_{2z}\}}{(-n_{x},-n_{y},0)}{A}{0}{(0,0,P_{1})}{(0,0,0)}
  \MOOJointRow{\{E\mathbin{\Vert} C_{4z}^{+}\}}{(-n_{y},n_{x},0)}{A}{0}{(0,0,P_{1})}{(0,0,0)}
  \MOOJointRow{\{E\mathbin{\Vert} C_{4z}^{-}\}}{(n_{y},-n_{x},0)}{A}{0}{(0,0,P_{1})}{(0,0,0)}
  \MOOJointRow{\{E\mathbin{\Vert} C_{2y}\}}{(-n_{x},n_{y},0)}{A}{0}{(0,0,-P_{1})}{(0,0,0)}
  \MOOJointRow{\{E\mathbin{\Vert} C_{2x}\}}{(n_{x},-n_{y},0)}{A}{0}{(0,0,-P_{1})}{(0,0,0)}
  \MOOJointRow{\{E\mathbin{\Vert} C_{2a}\}}{(n_{y},n_{x},0)}{A}{0}{(0,0,-P_{1})}{(0,0,0)}
  \MOOJointRow{\{E\mathbin{\Vert} C_{2b}\}}{(-n_{y},-n_{x},0)}{A}{0}{(0,0,-P_{1})}{(0,0,0)}
}
\MOOJointClass{8}{e}{\(G_{e}=\bigl\{\)\(\{E\mathbin{\Vert} E\}\),\allowbreak{} \(\{\Theta\mathbin{\Vert} E\}\),\allowbreak{} \(\{C_{2\perp}\Theta\mathbin{\Vert} C_{2y}\}\),\allowbreak{} \(\{C_{2\perp}\mathbin{\Vert} C_{2y}\}\)\(\bigr\}\)}{
  \MOOJointRow{\{E\mathbin{\Vert} E\}}{(n_{x},0,n_{z})}{A}{0}{(0,P_{1},0)}{(0,0,0)}
  \MOOJointRow{\{E\mathbin{\Vert} C_{2z}\}}{(-n_{x},0,n_{z})}{A}{0}{(0,-P_{1},0)}{(0,0,0)}
  \MOOJointRow{\{E\mathbin{\Vert} C_{4z}^{+}\}}{(0,n_{x},n_{z})}{A}{0}{(-P_{1},0,0)}{(0,0,0)}
  \MOOJointRow{\{E\mathbin{\Vert} C_{4z}^{-}\}}{(0,-n_{x},n_{z})}{A}{0}{(P_{1},0,0)}{(0,0,0)}
  \MOOJointRow{\{E\mathbin{\Vert} C_{2y}\}}{(-n_{x},0,-n_{z})}{A}{0}{(0,P_{1},0)}{(0,0,0)}
  \MOOJointRow{\{E\mathbin{\Vert} C_{2x}\}}{(n_{x},0,-n_{z})}{A}{0}{(0,-P_{1},0)}{(0,0,0)}
  \MOOJointRow{\{E\mathbin{\Vert} C_{2a}\}}{(0,n_{x},-n_{z})}{A}{0}{(P_{1},0,0)}{(0,0,0)}
  \MOOJointRow{\{E\mathbin{\Vert} C_{2b}\}}{(0,-n_{x},-n_{z})}{A}{0}{(-P_{1},0,0)}{(0,0,0)}
}
\MOOJointClass{8}{f}{\(G_{f}=\bigl\{\)\(\{E\mathbin{\Vert} E\}\),\allowbreak{} \(\{\Theta\mathbin{\Vert} E\}\),\allowbreak{} \(\{C_{2\perp}\Theta\mathbin{\Vert} C_{2b}\}\),\allowbreak{} \(\{C_{2\perp}\mathbin{\Vert} C_{2b}\}\)\(\bigr\}\)}{
  \MOOJointRow{\{E\mathbin{\Vert} E\}}{(n_{x},n_{x},n_{z})}{A}{0}{(-P_{1},P_{1},0)}{(0,0,0)}
  \MOOJointRow{\{E\mathbin{\Vert} C_{2z}\}}{(-n_{x},-n_{x},n_{z})}{A}{0}{(P_{1},-P_{1},0)}{(0,0,0)}
  \MOOJointRow{\{E\mathbin{\Vert} C_{4z}^{+}\}}{(-n_{x},n_{x},n_{z})}{A}{0}{(-P_{1},-P_{1},0)}{(0,0,0)}
  \MOOJointRow{\{E\mathbin{\Vert} C_{4z}^{-}\}}{(n_{x},-n_{x},n_{z})}{A}{0}{(P_{1},P_{1},0)}{(0,0,0)}
  \MOOJointRow{\{E\mathbin{\Vert} C_{2y}\}}{(-n_{x},n_{x},-n_{z})}{A}{0}{(P_{1},P_{1},0)}{(0,0,0)}
  \MOOJointRow{\{E\mathbin{\Vert} C_{2x}\}}{(n_{x},-n_{x},-n_{z})}{A}{0}{(-P_{1},-P_{1},0)}{(0,0,0)}
  \MOOJointRow{\{E\mathbin{\Vert} C_{2a}\}}{(n_{x},n_{x},-n_{z})}{A}{0}{(P_{1},-P_{1},0)}{(0,0,0)}
  \MOOJointRow{\{E\mathbin{\Vert} C_{2b}\}}{(-n_{x},-n_{x},-n_{z})}{A}{0}{(-P_{1},P_{1},0)}{(0,0,0)}
}
\MOOJointClass{16}{g}{\(G_{g}=\bigl\{\)\(\{E\mathbin{\Vert} E\}\),\allowbreak{} \(\{\Theta\mathbin{\Vert} E\}\)\(\bigr\}\)}{
  \MOOJointRow{\{E\mathbin{\Vert} E\}}{(n_{x},n_{y},n_{z})}{A}{0}{(P_{3},P_{2},P_{1})}{(0,0,0)}
  \MOOJointRow{\{E\mathbin{\Vert} C_{2z}\}}{(-n_{x},-n_{y},n_{z})}{A}{0}{(-P_{3},-P_{2},P_{1})}{(0,0,0)}
  \MOOJointRow{\{E\mathbin{\Vert} C_{4z}^{+}\}}{(-n_{y},n_{x},n_{z})}{A}{0}{(-P_{2},P_{3},P_{1})}{(0,0,0)}
  \MOOJointRow{\{E\mathbin{\Vert} C_{4z}^{-}\}}{(n_{y},-n_{x},n_{z})}{A}{0}{(P_{2},-P_{3},P_{1})}{(0,0,0)}
  \MOOJointRow{\{E\mathbin{\Vert} C_{2y}\}}{(-n_{x},n_{y},-n_{z})}{A}{0}{(-P_{3},P_{2},-P_{1})}{(0,0,0)}
  \MOOJointRow{\{E\mathbin{\Vert} C_{2x}\}}{(n_{x},-n_{y},-n_{z})}{A}{0}{(P_{3},-P_{2},-P_{1})}{(0,0,0)}
  \MOOJointRow{\{E\mathbin{\Vert} C_{2a}\}}{(n_{y},n_{x},-n_{z})}{A}{0}{(P_{2},P_{3},-P_{1})}{(0,0,0)}
  \MOOJointRow{\{E\mathbin{\Vert} C_{2b}\}}{(-n_{y},-n_{x},-n_{z})}{A}{0}{(-P_{2},-P_{3},-P_{1})}{(0,0,0)}
  \MOOJointRow{\{C_{2\perp}\Theta\mathbin{\Vert} E\}}{(-n_{x},-n_{y},-n_{z})}{A}{0}{(P_{3},P_{2},P_{1})}{(0,0,0)}
  \MOOJointRow{\{C_{2\perp}\Theta\mathbin{\Vert} C_{2z}\}}{(n_{x},n_{y},-n_{z})}{A}{0}{(-P_{3},-P_{2},P_{1})}{(0,0,0)}
  \MOOJointRow{\{C_{2\perp}\Theta\mathbin{\Vert} C_{4z}^{+}\}}{(n_{y},-n_{x},-n_{z})}{A}{0}{(-P_{2},P_{3},P_{1})}{(0,0,0)}
  \MOOJointRow{\{C_{2\perp}\Theta\mathbin{\Vert} C_{4z}^{-}\}}{(-n_{y},n_{x},-n_{z})}{A}{0}{(P_{2},-P_{3},P_{1})}{(0,0,0)}
  \MOOJointRow{\{C_{2\perp}\Theta\mathbin{\Vert} C_{2y}\}}{(n_{x},-n_{y},n_{z})}{A}{0}{(-P_{3},P_{2},-P_{1})}{(0,0,0)}
  \MOOJointRow{\{C_{2\perp}\Theta\mathbin{\Vert} C_{2x}\}}{(-n_{x},n_{y},n_{z})}{A}{0}{(P_{3},-P_{2},-P_{1})}{(0,0,0)}
  \MOOJointRow{\{C_{2\perp}\Theta\mathbin{\Vert} C_{2a}\}}{(-n_{y},-n_{x},n_{z})}{A}{0}{(P_{2},P_{3},-P_{1})}{(0,0,0)}
  \MOOJointRow{\{C_{2\perp}\Theta\mathbin{\Vert} C_{2b}\}}{(n_{y},n_{x},n_{z})}{A}{0}{(-P_{2},-P_{3},-P_{1})}{(0,0,0)}
}
\MOOJointEndTable

\MOOJointTable{Wyckoff MOOs and tensorial forms for \mbox{\texttt{99.1.1.1.L}}, \mbox{\texttt{100.1.1.1.L}}, \mbox{\texttt{101.1.1.1.L}}, \mbox{\texttt{102.1.1.1.L}}, \mbox{\texttt{103.1.1.1.L}}, \mbox{\texttt{104.1.1.1.L}}, \mbox{\texttt{105.1.1.1.L}}, \mbox{\texttt{106.1.1.1.L}}, \mbox{\texttt{107.1.1.1.L}}, \mbox{\texttt{108.1.1.1.L}}, \mbox{\texttt{109.1.1.1.L}}, \mbox{\texttt{110.1.1.1.L}}}{tab:magnetic-orientation-057,tab:moo-responses-057}
\MOOJointClass{2}{a}{\(G_{a}=\bigl\{\)\(\{E\mathbin{\Vert} E\}\),\allowbreak{} \(\{E\mathbin{\Vert} C_{2z}\}\),\allowbreak{} \(\{E\mathbin{\Vert} C_{4z}^{+}\}\),\allowbreak{} \(\{E\mathbin{\Vert} C_{4z}^{-}\}\),\allowbreak{} \(\{C_{2\perp}\Theta\mathbin{\Vert} \sigma_{y}\}\),\allowbreak{} \(\{C_{2\perp}\Theta\mathbin{\Vert} \sigma_{x}\}\),\allowbreak{} \(\{C_{2\perp}\Theta\mathbin{\Vert} \sigma_{da}\}\),\allowbreak{} \(\{C_{2\perp}\Theta\mathbin{\Vert} \sigma_{db}\}\)\(\bigr\}\)}{
  \MOOJointRow{\{E\mathbin{\Vert} E\}}{(0,0,1)}{0}{B}{(0,0,P_{1})}{(0,0,M_{1})}
  \MOOJointRow{\{E\mathbin{\Vert} \sigma_{y}\}}{(0,0,-1)}{0}{-B}{(0,0,P_{1})}{(0,0,-M_{1})}
}
\MOOJointClass{4}{b}{\(G_{b}=\bigl\{\)\(\{E\mathbin{\Vert} E\}\),\allowbreak{} \(\{E\mathbin{\Vert} \sigma_{y}\}\),\allowbreak{} \(\{C_{2\perp}\Theta\mathbin{\Vert} C_{2z}\}\),\allowbreak{} \(\{C_{2\perp}\Theta\mathbin{\Vert} \sigma_{x}\}\)\(\bigr\}\)}{
  \MOOJointRow{\{E\mathbin{\Vert} E\}}{(0,1,0)}{0}{0}{(0,0,P_{1})}{(0,M_{1},0)}
  \MOOJointRow{\{E\mathbin{\Vert} C_{2z}\}}{(0,-1,0)}{0}{0}{(0,0,P_{1})}{(0,-M_{1},0)}
  \MOOJointRow{\{E\mathbin{\Vert} C_{4z}^{+}\}}{(-1,0,0)}{0}{0}{(0,0,P_{1})}{(-M_{1},0,0)}
  \MOOJointRow{\{E\mathbin{\Vert} C_{4z}^{-}\}}{(1,0,0)}{0}{0}{(0,0,P_{1})}{(M_{1},0,0)}
}
\MOOJointClass{4}{c}{\(G_{c}=\bigl\{\)\(\{E\mathbin{\Vert} E\}\),\allowbreak{} \(\{E\mathbin{\Vert} \sigma_{db}\}\),\allowbreak{} \(\{C_{2\perp}\Theta\mathbin{\Vert} C_{2z}\}\),\allowbreak{} \(\{C_{2\perp}\Theta\mathbin{\Vert} \sigma_{da}\}\)\(\bigr\}\)}{
  \MOOJointRow{\{E\mathbin{\Vert} E\}}{(1,-1,0)}{0}{0}{(0,0,P_{1})}{(-M_{1},M_{1},0)}
  \MOOJointRow{\{E\mathbin{\Vert} C_{2z}\}}{(-1,1,0)}{0}{0}{(0,0,P_{1})}{(M_{1},-M_{1},0)}
  \MOOJointRow{\{E\mathbin{\Vert} C_{4z}^{+}\}}{(1,1,0)}{0}{0}{(0,0,P_{1})}{(-M_{1},-M_{1},0)}
  \MOOJointRow{\{E\mathbin{\Vert} C_{4z}^{-}\}}{(-1,-1,0)}{0}{0}{(0,0,P_{1})}{(M_{1},M_{1},0)}
}
\MOOJointClass{8}{d}{\(G_{d}=\bigl\{\)\(\{E\mathbin{\Vert} E\}\),\allowbreak{} \(\{C_{2\perp}\Theta\mathbin{\Vert} C_{2z}\}\)\(\bigr\}\)}{
  \MOOJointRow{\{E\mathbin{\Vert} E\}}{(n_{x},n_{y},0)}{A}{0}{(0,0,P_{1})}{(M_{2},M_{1},0)}
  \MOOJointRow{\{E\mathbin{\Vert} C_{2z}\}}{(-n_{x},-n_{y},0)}{A}{0}{(0,0,P_{1})}{(-M_{2},-M_{1},0)}
  \MOOJointRow{\{E\mathbin{\Vert} C_{4z}^{+}\}}{(-n_{y},n_{x},0)}{A}{0}{(0,0,P_{1})}{(-M_{1},M_{2},0)}
  \MOOJointRow{\{E\mathbin{\Vert} C_{4z}^{-}\}}{(n_{y},-n_{x},0)}{A}{0}{(0,0,P_{1})}{(M_{1},-M_{2},0)}
  \MOOJointRow{\{E\mathbin{\Vert} \sigma_{y}\}}{(-n_{x},n_{y},0)}{-A}{0}{(0,0,P_{1})}{(-M_{2},M_{1},0)}
  \MOOJointRow{\{E\mathbin{\Vert} \sigma_{x}\}}{(n_{x},-n_{y},0)}{-A}{0}{(0,0,P_{1})}{(M_{2},-M_{1},0)}
  \MOOJointRow{\{E\mathbin{\Vert} \sigma_{da}\}}{(n_{y},n_{x},0)}{-A}{0}{(0,0,P_{1})}{(M_{1},M_{2},0)}
  \MOOJointRow{\{E\mathbin{\Vert} \sigma_{db}\}}{(-n_{y},-n_{x},0)}{-A}{0}{(0,0,P_{1})}{(-M_{1},-M_{2},0)}
}
\MOOJointClass{8}{e}{\(G_{e}=\bigl\{\)\(\{E\mathbin{\Vert} E\}\),\allowbreak{} \(\{C_{2\perp}\Theta\mathbin{\Vert} \sigma_{y}\}\)\(\bigr\}\)}{
  \MOOJointRow{\{E\mathbin{\Vert} E\}}{(n_{x},0,n_{z})}{0}{B}{(P_{2},0,P_{1})}{(M_{2},0,M_{1})}
  \MOOJointRow{\{E\mathbin{\Vert} C_{2z}\}}{(-n_{x},0,n_{z})}{0}{B}{(-P_{2},0,P_{1})}{(-M_{2},0,M_{1})}
  \MOOJointRow{\{E\mathbin{\Vert} C_{4z}^{+}\}}{(0,n_{x},n_{z})}{0}{B}{(0,P_{2},P_{1})}{(0,M_{2},M_{1})}
  \MOOJointRow{\{E\mathbin{\Vert} C_{4z}^{-}\}}{(0,-n_{x},n_{z})}{0}{B}{(0,-P_{2},P_{1})}{(0,-M_{2},M_{1})}
  \MOOJointRow{\{E\mathbin{\Vert} \sigma_{y}\}}{(-n_{x},0,-n_{z})}{0}{-B}{(P_{2},0,P_{1})}{(-M_{2},0,-M_{1})}
  \MOOJointRow{\{E\mathbin{\Vert} \sigma_{x}\}}{(n_{x},0,-n_{z})}{0}{-B}{(-P_{2},0,P_{1})}{(M_{2},0,-M_{1})}
  \MOOJointRow{\{E\mathbin{\Vert} \sigma_{da}\}}{(0,n_{x},-n_{z})}{0}{-B}{(0,-P_{2},P_{1})}{(0,M_{2},-M_{1})}
  \MOOJointRow{\{E\mathbin{\Vert} \sigma_{db}\}}{(0,-n_{x},-n_{z})}{0}{-B}{(0,P_{2},P_{1})}{(0,-M_{2},-M_{1})}
}
\MOOJointClass{8}{f}{\(G_{f}=\bigl\{\)\(\{E\mathbin{\Vert} E\}\),\allowbreak{} \(\{C_{2\perp}\Theta\mathbin{\Vert} \sigma_{db}\}\)\(\bigr\}\)}{
  \MOOJointRow{\{E\mathbin{\Vert} E\}}{(n_{x},n_{x},n_{z})}{0}{B}{(P_{2},P_{2},P_{1})}{(M_{2},M_{2},M_{1})}
  \MOOJointRow{\{E\mathbin{\Vert} C_{2z}\}}{(-n_{x},-n_{x},n_{z})}{0}{B}{(-P_{2},-P_{2},P_{1})}{(-M_{2},-M_{2},M_{1})}
  \MOOJointRow{\{E\mathbin{\Vert} C_{4z}^{+}\}}{(-n_{x},n_{x},n_{z})}{0}{B}{(-P_{2},P_{2},P_{1})}{(-M_{2},M_{2},M_{1})}
  \MOOJointRow{\{E\mathbin{\Vert} C_{4z}^{-}\}}{(n_{x},-n_{x},n_{z})}{0}{B}{(P_{2},-P_{2},P_{1})}{(M_{2},-M_{2},M_{1})}
  \MOOJointRow{\{E\mathbin{\Vert} \sigma_{y}\}}{(-n_{x},n_{x},-n_{z})}{0}{-B}{(P_{2},-P_{2},P_{1})}{(-M_{2},M_{2},-M_{1})}
  \MOOJointRow{\{E\mathbin{\Vert} \sigma_{x}\}}{(n_{x},-n_{x},-n_{z})}{0}{-B}{(-P_{2},P_{2},P_{1})}{(M_{2},-M_{2},-M_{1})}
  \MOOJointRow{\{E\mathbin{\Vert} \sigma_{da}\}}{(n_{x},n_{x},-n_{z})}{0}{-B}{(-P_{2},-P_{2},P_{1})}{(M_{2},M_{2},-M_{1})}
  \MOOJointRow{\{E\mathbin{\Vert} \sigma_{db}\}}{(-n_{x},-n_{x},-n_{z})}{0}{-B}{(P_{2},P_{2},P_{1})}{(-M_{2},-M_{2},-M_{1})}
}
\MOOJointClass{16}{g}{\(G_{g}=\bigl\{\)\(\{E\mathbin{\Vert} E\}\)\(\bigr\}\)}{
  \MOOJointRow{\{E\mathbin{\Vert} E\}}{(n_{x},n_{y},n_{z})}{A}{B}{(P_{3},P_{2},P_{1})}{(M_{3},M_{2},M_{1})}
  \MOOJointRow{\{E\mathbin{\Vert} C_{2z}\}}{(-n_{x},-n_{y},n_{z})}{A}{B}{(-P_{3},-P_{2},P_{1})}{(-M_{3},-M_{2},M_{1})}
  \MOOJointRow{\{E\mathbin{\Vert} C_{4z}^{+}\}}{(-n_{y},n_{x},n_{z})}{A}{B}{(-P_{2},P_{3},P_{1})}{(-M_{2},M_{3},M_{1})}
  \MOOJointRow{\{E\mathbin{\Vert} C_{4z}^{-}\}}{(n_{y},-n_{x},n_{z})}{A}{B}{(P_{2},-P_{3},P_{1})}{(M_{2},-M_{3},M_{1})}
  \MOOJointRow{\{E\mathbin{\Vert} \sigma_{y}\}}{(-n_{x},n_{y},-n_{z})}{-A}{-B}{(P_{3},-P_{2},P_{1})}{(-M_{3},M_{2},-M_{1})}
  \MOOJointRow{\{E\mathbin{\Vert} \sigma_{x}\}}{(n_{x},-n_{y},-n_{z})}{-A}{-B}{(-P_{3},P_{2},P_{1})}{(M_{3},-M_{2},-M_{1})}
  \MOOJointRow{\{E\mathbin{\Vert} \sigma_{da}\}}{(n_{y},n_{x},-n_{z})}{-A}{-B}{(-P_{2},-P_{3},P_{1})}{(M_{2},M_{3},-M_{1})}
  \MOOJointRow{\{E\mathbin{\Vert} \sigma_{db}\}}{(-n_{y},-n_{x},-n_{z})}{-A}{-B}{(P_{2},P_{3},P_{1})}{(-M_{2},-M_{3},-M_{1})}
  \MOOJointRow{\{C_{2\perp}\Theta\mathbin{\Vert} E\}}{(-n_{x},-n_{y},-n_{z})}{A}{-B}{(P_{3},P_{2},P_{1})}{(-M_{3},-M_{2},-M_{1})}
  \MOOJointRow{\{C_{2\perp}\Theta\mathbin{\Vert} C_{2z}\}}{(n_{x},n_{y},-n_{z})}{A}{-B}{(-P_{3},-P_{2},P_{1})}{(M_{3},M_{2},-M_{1})}
  \MOOJointRow{\{C_{2\perp}\Theta\mathbin{\Vert} C_{4z}^{+}\}}{(n_{y},-n_{x},-n_{z})}{A}{-B}{(-P_{2},P_{3},P_{1})}{(M_{2},-M_{3},-M_{1})}
  \MOOJointRow{\{C_{2\perp}\Theta\mathbin{\Vert} C_{4z}^{-}\}}{(-n_{y},n_{x},-n_{z})}{A}{-B}{(P_{2},-P_{3},P_{1})}{(-M_{2},M_{3},-M_{1})}
  \MOOJointRow{\{C_{2\perp}\Theta\mathbin{\Vert} \sigma_{y}\}}{(n_{x},-n_{y},n_{z})}{-A}{B}{(P_{3},-P_{2},P_{1})}{(M_{3},-M_{2},M_{1})}
  \MOOJointRow{\{C_{2\perp}\Theta\mathbin{\Vert} \sigma_{x}\}}{(-n_{x},n_{y},n_{z})}{-A}{B}{(-P_{3},P_{2},P_{1})}{(-M_{3},M_{2},M_{1})}
  \MOOJointRow{\{C_{2\perp}\Theta\mathbin{\Vert} \sigma_{da}\}}{(-n_{y},-n_{x},n_{z})}{-A}{B}{(-P_{2},-P_{3},P_{1})}{(-M_{2},-M_{3},M_{1})}
  \MOOJointRow{\{C_{2\perp}\Theta\mathbin{\Vert} \sigma_{db}\}}{(n_{y},n_{x},n_{z})}{-A}{B}{(P_{2},P_{3},P_{1})}{(M_{2},M_{3},M_{1})}
}
\MOOJointEndTable

\MOOJointTable{Wyckoff MOOs and tensorial forms for \mbox{\texttt{99.1.2.1.L}}, \mbox{\texttt{100.1.2.1.L}}, \mbox{\texttt{101.1.2.1.L}}, \mbox{\texttt{102.1.2.1.L}}, \mbox{\texttt{103.1.2.1.L}}, \mbox{\texttt{104.1.2.1.L}}, \mbox{\texttt{105.1.2.1.L}}, \mbox{\texttt{106.1.2.1.L}}, \mbox{\texttt{107.1.2.1.L}}, \mbox{\texttt{108.1.2.1.L}}, \mbox{\texttt{109.1.2.1.L}}, \mbox{\texttt{110.1.2.1.L}}}{tab:magnetic-orientation-058,tab:moo-responses-058}
\MOOJointClass{2}{a}{\(G_{a}=\bigl\{\)\(\{E\mathbin{\Vert} E\}\),\allowbreak{} \(\{E\mathbin{\Vert} C_{2z}\}\),\allowbreak{} \(\{E\mathbin{\Vert} C_{4z}^{+}\}\),\allowbreak{} \(\{E\mathbin{\Vert} C_{4z}^{-}\}\),\allowbreak{} \(\{C_{2\perp}\mathbin{\Vert} \sigma_{y}\}\),\allowbreak{} \(\{C_{2\perp}\mathbin{\Vert} \sigma_{x}\}\),\allowbreak{} \(\{C_{2\perp}\mathbin{\Vert} \sigma_{da}\}\),\allowbreak{} \(\{C_{2\perp}\mathbin{\Vert} \sigma_{db}\}\)\(\bigr\}\)}{
  \MOOJointRow{\{E\mathbin{\Vert} E\}}{(0,0,1)}{0}{0}{(0,0,P_{1})}{(0,0,0)}
  \MOOJointRow{\{\Theta\mathbin{\Vert} \sigma_{y}\}}{(0,0,-1)}{0}{0}{(0,0,P_{1})}{(0,0,0)}
}
\MOOJointClass{4}{b}{\(G_{b}=\bigl\{\)\(\{E\mathbin{\Vert} E\}\),\allowbreak{} \(\{\Theta\mathbin{\Vert} \sigma_{y}\}\),\allowbreak{} \(\{C_{2\perp}\Theta\mathbin{\Vert} C_{2z}\}\),\allowbreak{} \(\{C_{2\perp}\mathbin{\Vert} \sigma_{x}\}\)\(\bigr\}\)}{
  \MOOJointRow{\{E\mathbin{\Vert} E\}}{(0,1,0)}{0}{0}{(0,0,P_{1})}{(M_{1},0,0)}
  \MOOJointRow{\{E\mathbin{\Vert} C_{2z}\}}{(0,-1,0)}{0}{0}{(0,0,P_{1})}{(-M_{1},0,0)}
  \MOOJointRow{\{E\mathbin{\Vert} C_{4z}^{+}\}}{(-1,0,0)}{0}{0}{(0,0,P_{1})}{(0,M_{1},0)}
  \MOOJointRow{\{E\mathbin{\Vert} C_{4z}^{-}\}}{(1,0,0)}{0}{0}{(0,0,P_{1})}{(0,-M_{1},0)}
}
\MOOJointClass{4}{c}{\(G_{c}=\bigl\{\)\(\{E\mathbin{\Vert} E\}\),\allowbreak{} \(\{\Theta\mathbin{\Vert} \sigma_{db}\}\),\allowbreak{} \(\{C_{2\perp}\Theta\mathbin{\Vert} C_{2z}\}\),\allowbreak{} \(\{C_{2\perp}\mathbin{\Vert} \sigma_{da}\}\)\(\bigr\}\)}{
  \MOOJointRow{\{E\mathbin{\Vert} E\}}{(1,-1,0)}{0}{0}{(0,0,P_{1})}{(M_{1},M_{1},0)}
  \MOOJointRow{\{E\mathbin{\Vert} C_{2z}\}}{(-1,1,0)}{0}{0}{(0,0,P_{1})}{(-M_{1},-M_{1},0)}
  \MOOJointRow{\{E\mathbin{\Vert} C_{4z}^{+}\}}{(1,1,0)}{0}{0}{(0,0,P_{1})}{(-M_{1},M_{1},0)}
  \MOOJointRow{\{E\mathbin{\Vert} C_{4z}^{-}\}}{(-1,-1,0)}{0}{0}{(0,0,P_{1})}{(M_{1},-M_{1},0)}
}
\MOOJointClass{8}{d}{\(G_{d}=\bigl\{\)\(\{E\mathbin{\Vert} E\}\),\allowbreak{} \(\{C_{2\perp}\Theta\mathbin{\Vert} C_{2z}\}\)\(\bigr\}\)}{
  \MOOJointRow{\{E\mathbin{\Vert} E\}}{(n_{x},n_{y},0)}{A}{0}{(0,0,P_{1})}{(M_{2},M_{1},0)}
  \MOOJointRow{\{E\mathbin{\Vert} C_{2z}\}}{(-n_{x},-n_{y},0)}{A}{0}{(0,0,P_{1})}{(-M_{2},-M_{1},0)}
  \MOOJointRow{\{E\mathbin{\Vert} C_{4z}^{+}\}}{(-n_{y},n_{x},0)}{A}{0}{(0,0,P_{1})}{(-M_{1},M_{2},0)}
  \MOOJointRow{\{E\mathbin{\Vert} C_{4z}^{-}\}}{(n_{y},-n_{x},0)}{A}{0}{(0,0,P_{1})}{(M_{1},-M_{2},0)}
  \MOOJointRow{\{\Theta\mathbin{\Vert} \sigma_{y}\}}{(-n_{x},n_{y},0)}{-A}{0}{(0,0,P_{1})}{(M_{2},-M_{1},0)}
  \MOOJointRow{\{\Theta\mathbin{\Vert} \sigma_{x}\}}{(n_{x},-n_{y},0)}{-A}{0}{(0,0,P_{1})}{(-M_{2},M_{1},0)}
  \MOOJointRow{\{\Theta\mathbin{\Vert} \sigma_{da}\}}{(n_{y},n_{x},0)}{-A}{0}{(0,0,P_{1})}{(-M_{1},-M_{2},0)}
  \MOOJointRow{\{\Theta\mathbin{\Vert} \sigma_{db}\}}{(-n_{y},-n_{x},0)}{-A}{0}{(0,0,P_{1})}{(M_{1},M_{2},0)}
}
\MOOJointClass{8}{e}{\(G_{e}=\bigl\{\)\(\{E\mathbin{\Vert} E\}\),\allowbreak{} \(\{C_{2\perp}\mathbin{\Vert} \sigma_{y}\}\)\(\bigr\}\)}{
  \MOOJointRow{\{E\mathbin{\Vert} E\}}{(n_{x},0,n_{z})}{0}{0}{(P_{2},0,P_{1})}{(0,M_{1},0)}
  \MOOJointRow{\{E\mathbin{\Vert} C_{2z}\}}{(-n_{x},0,n_{z})}{0}{0}{(-P_{2},0,P_{1})}{(0,-M_{1},0)}
  \MOOJointRow{\{E\mathbin{\Vert} C_{4z}^{+}\}}{(0,n_{x},n_{z})}{0}{0}{(0,P_{2},P_{1})}{(-M_{1},0,0)}
  \MOOJointRow{\{E\mathbin{\Vert} C_{4z}^{-}\}}{(0,-n_{x},n_{z})}{0}{0}{(0,-P_{2},P_{1})}{(M_{1},0,0)}
  \MOOJointRow{\{\Theta\mathbin{\Vert} \sigma_{y}\}}{(-n_{x},0,-n_{z})}{0}{0}{(P_{2},0,P_{1})}{(0,-M_{1},0)}
  \MOOJointRow{\{\Theta\mathbin{\Vert} \sigma_{x}\}}{(n_{x},0,-n_{z})}{0}{0}{(-P_{2},0,P_{1})}{(0,M_{1},0)}
  \MOOJointRow{\{\Theta\mathbin{\Vert} \sigma_{da}\}}{(0,n_{x},-n_{z})}{0}{0}{(0,-P_{2},P_{1})}{(-M_{1},0,0)}
  \MOOJointRow{\{\Theta\mathbin{\Vert} \sigma_{db}\}}{(0,-n_{x},-n_{z})}{0}{0}{(0,P_{2},P_{1})}{(M_{1},0,0)}
}
\MOOJointClass{8}{f}{\(G_{f}=\bigl\{\)\(\{E\mathbin{\Vert} E\}\),\allowbreak{} \(\{C_{2\perp}\mathbin{\Vert} \sigma_{db}\}\)\(\bigr\}\)}{
  \MOOJointRow{\{E\mathbin{\Vert} E\}}{(n_{x},n_{x},n_{z})}{0}{0}{(P_{2},P_{2},P_{1})}{(-M_{1},M_{1},0)}
  \MOOJointRow{\{E\mathbin{\Vert} C_{2z}\}}{(-n_{x},-n_{x},n_{z})}{0}{0}{(-P_{2},-P_{2},P_{1})}{(M_{1},-M_{1},0)}
  \MOOJointRow{\{E\mathbin{\Vert} C_{4z}^{+}\}}{(-n_{x},n_{x},n_{z})}{0}{0}{(-P_{2},P_{2},P_{1})}{(-M_{1},-M_{1},0)}
  \MOOJointRow{\{E\mathbin{\Vert} C_{4z}^{-}\}}{(n_{x},-n_{x},n_{z})}{0}{0}{(P_{2},-P_{2},P_{1})}{(M_{1},M_{1},0)}
  \MOOJointRow{\{\Theta\mathbin{\Vert} \sigma_{y}\}}{(-n_{x},n_{x},-n_{z})}{0}{0}{(P_{2},-P_{2},P_{1})}{(-M_{1},-M_{1},0)}
  \MOOJointRow{\{\Theta\mathbin{\Vert} \sigma_{x}\}}{(n_{x},-n_{x},-n_{z})}{0}{0}{(-P_{2},P_{2},P_{1})}{(M_{1},M_{1},0)}
  \MOOJointRow{\{\Theta\mathbin{\Vert} \sigma_{da}\}}{(n_{x},n_{x},-n_{z})}{0}{0}{(-P_{2},-P_{2},P_{1})}{(-M_{1},M_{1},0)}
  \MOOJointRow{\{\Theta\mathbin{\Vert} \sigma_{db}\}}{(-n_{x},-n_{x},-n_{z})}{0}{0}{(P_{2},P_{2},P_{1})}{(M_{1},-M_{1},0)}
}
\MOOJointClass{16}{g}{\(G_{g}=\bigl\{\)\(\{E\mathbin{\Vert} E\}\)\(\bigr\}\)}{
  \MOOJointRow{\{E\mathbin{\Vert} E\}}{(n_{x},n_{y},n_{z})}{A}{B}{(P_{3},P_{2},P_{1})}{(M_{3},M_{2},M_{1})}
  \MOOJointRow{\{E\mathbin{\Vert} C_{2z}\}}{(-n_{x},-n_{y},n_{z})}{A}{B}{(-P_{3},-P_{2},P_{1})}{(-M_{3},-M_{2},M_{1})}
  \MOOJointRow{\{E\mathbin{\Vert} C_{4z}^{+}\}}{(-n_{y},n_{x},n_{z})}{A}{B}{(-P_{2},P_{3},P_{1})}{(-M_{2},M_{3},M_{1})}
  \MOOJointRow{\{E\mathbin{\Vert} C_{4z}^{-}\}}{(n_{y},-n_{x},n_{z})}{A}{B}{(P_{2},-P_{3},P_{1})}{(M_{2},-M_{3},M_{1})}
  \MOOJointRow{\{\Theta\mathbin{\Vert} \sigma_{y}\}}{(-n_{x},n_{y},-n_{z})}{-A}{B}{(P_{3},-P_{2},P_{1})}{(M_{3},-M_{2},M_{1})}
  \MOOJointRow{\{\Theta\mathbin{\Vert} \sigma_{x}\}}{(n_{x},-n_{y},-n_{z})}{-A}{B}{(-P_{3},P_{2},P_{1})}{(-M_{3},M_{2},M_{1})}
  \MOOJointRow{\{\Theta\mathbin{\Vert} \sigma_{da}\}}{(n_{y},n_{x},-n_{z})}{-A}{B}{(-P_{2},-P_{3},P_{1})}{(-M_{2},-M_{3},M_{1})}
  \MOOJointRow{\{\Theta\mathbin{\Vert} \sigma_{db}\}}{(-n_{y},-n_{x},-n_{z})}{-A}{B}{(P_{2},P_{3},P_{1})}{(M_{2},M_{3},M_{1})}
  \MOOJointRow{\{C_{2\perp}\Theta\mathbin{\Vert} E\}}{(-n_{x},-n_{y},-n_{z})}{A}{-B}{(P_{3},P_{2},P_{1})}{(-M_{3},-M_{2},-M_{1})}
  \MOOJointRow{\{C_{2\perp}\Theta\mathbin{\Vert} C_{2z}\}}{(n_{x},n_{y},-n_{z})}{A}{-B}{(-P_{3},-P_{2},P_{1})}{(M_{3},M_{2},-M_{1})}
  \MOOJointRow{\{C_{2\perp}\Theta\mathbin{\Vert} C_{4z}^{+}\}}{(n_{y},-n_{x},-n_{z})}{A}{-B}{(-P_{2},P_{3},P_{1})}{(M_{2},-M_{3},-M_{1})}
  \MOOJointRow{\{C_{2\perp}\Theta\mathbin{\Vert} C_{4z}^{-}\}}{(-n_{y},n_{x},-n_{z})}{A}{-B}{(P_{2},-P_{3},P_{1})}{(-M_{2},M_{3},-M_{1})}
  \MOOJointRow{\{C_{2\perp}\mathbin{\Vert} \sigma_{y}\}}{(n_{x},-n_{y},n_{z})}{-A}{-B}{(P_{3},-P_{2},P_{1})}{(-M_{3},M_{2},-M_{1})}
  \MOOJointRow{\{C_{2\perp}\mathbin{\Vert} \sigma_{x}\}}{(-n_{x},n_{y},n_{z})}{-A}{-B}{(-P_{3},P_{2},P_{1})}{(M_{3},-M_{2},-M_{1})}
  \MOOJointRow{\{C_{2\perp}\mathbin{\Vert} \sigma_{da}\}}{(-n_{y},-n_{x},n_{z})}{-A}{-B}{(-P_{2},-P_{3},P_{1})}{(M_{2},M_{3},-M_{1})}
  \MOOJointRow{\{C_{2\perp}\mathbin{\Vert} \sigma_{db}\}}{(n_{y},n_{x},n_{z})}{-A}{-B}{(P_{2},P_{3},P_{1})}{(-M_{2},-M_{3},-M_{1})}
}
\MOOJointEndTable

\MOOJointTable{Wyckoff MOOs and tensorial forms for \mbox{\texttt{99.1.2.2.L}}, \mbox{\texttt{100.1.2.2.L}}, \mbox{\texttt{101.1.2.2.L}}, \mbox{\texttt{102.1.2.2.L}}, \mbox{\texttt{103.1.2.2.L}}, \mbox{\texttt{104.1.2.2.L}}, \mbox{\texttt{105.1.2.2.L}}, \mbox{\texttt{106.1.2.2.L}}, \mbox{\texttt{107.1.2.3.L}}, \mbox{\texttt{108.1.2.3.L}}, \mbox{\texttt{109.1.2.3.L}}, \mbox{\texttt{110.1.2.3.L}}}{tab:magnetic-orientation-059,tab:moo-responses-059}
\MOOJointClass{2}{a}{\(G_{a}=\bigl\{\)\(\{E\mathbin{\Vert} E\}\),\allowbreak{} \(\{E\mathbin{\Vert} C_{2z}\}\),\allowbreak{} \(\{\Theta\mathbin{\Vert} C_{4z}^{+}\}\),\allowbreak{} \(\{\Theta\mathbin{\Vert} C_{4z}^{-}\}\),\allowbreak{} \(\{C_{2\perp}\Theta\mathbin{\Vert} \sigma_{da}\}\),\allowbreak{} \(\{C_{2\perp}\Theta\mathbin{\Vert} \sigma_{db}\}\),\allowbreak{} \(\{C_{2\perp}\mathbin{\Vert} \sigma_{y}\}\),\allowbreak{} \(\{C_{2\perp}\mathbin{\Vert} \sigma_{x}\}\)\(\bigr\}\)}{
  \MOOJointRow{\{E\mathbin{\Vert} E\}}{(0,0,1)}{0}{0}{(0,0,P_{1})}{(0,0,0)}
  \MOOJointRow{\{E\mathbin{\Vert} \sigma_{da}\}}{(0,0,-1)}{0}{0}{(0,0,P_{1})}{(0,0,0)}
}
\MOOJointClass{4}{b}{\(G_{b}=\bigl\{\)\(\{E\mathbin{\Vert} E\}\),\allowbreak{} \(\{E\mathbin{\Vert} \sigma_{da}\}\),\allowbreak{} \(\{C_{2\perp}\Theta\mathbin{\Vert} C_{2z}\}\),\allowbreak{} \(\{C_{2\perp}\Theta\mathbin{\Vert} \sigma_{db}\}\)\(\bigr\}\)}{
  \MOOJointRow{\{E\mathbin{\Vert} E\}}{(1,1,0)}{0}{0}{(0,0,P_{1})}{(M_{1},M_{1},0)}
  \MOOJointRow{\{E\mathbin{\Vert} C_{2z}\}}{(-1,-1,0)}{0}{0}{(0,0,P_{1})}{(-M_{1},-M_{1},0)}
  \MOOJointRow{\{\Theta\mathbin{\Vert} C_{4z}^{+}\}}{(-1,1,0)}{0}{0}{(0,0,P_{1})}{(M_{1},-M_{1},0)}
  \MOOJointRow{\{\Theta\mathbin{\Vert} C_{4z}^{-}\}}{(1,-1,0)}{0}{0}{(0,0,P_{1})}{(-M_{1},M_{1},0)}
}
\MOOJointClass{4}{c}{\(G_{c}=\bigl\{\)\(\{E\mathbin{\Vert} E\}\),\allowbreak{} \(\{\Theta\mathbin{\Vert} \sigma_{y}\}\),\allowbreak{} \(\{C_{2\perp}\Theta\mathbin{\Vert} C_{2z}\}\),\allowbreak{} \(\{C_{2\perp}\mathbin{\Vert} \sigma_{x}\}\)\(\bigr\}\)}{
  \MOOJointRow{\{E\mathbin{\Vert} E\}}{(0,1,0)}{0}{0}{(0,0,P_{1})}{(M_{1},0,0)}
  \MOOJointRow{\{E\mathbin{\Vert} C_{2z}\}}{(0,-1,0)}{0}{0}{(0,0,P_{1})}{(-M_{1},0,0)}
  \MOOJointRow{\{E\mathbin{\Vert} \sigma_{da}\}}{(1,0,0)}{0}{0}{(0,0,P_{1})}{(0,M_{1},0)}
  \MOOJointRow{\{E\mathbin{\Vert} \sigma_{db}\}}{(-1,0,0)}{0}{0}{(0,0,P_{1})}{(0,-M_{1},0)}
}
\MOOJointClass{8}{d}{\(G_{d}=\bigl\{\)\(\{E\mathbin{\Vert} E\}\),\allowbreak{} \(\{C_{2\perp}\Theta\mathbin{\Vert} C_{2z}\}\)\(\bigr\}\)}{
  \MOOJointRow{\{E\mathbin{\Vert} E\}}{(n_{x},n_{y},0)}{A}{0}{(0,0,P_{1})}{(M_{2},M_{1},0)}
  \MOOJointRow{\{E\mathbin{\Vert} C_{2z}\}}{(-n_{x},-n_{y},0)}{A}{0}{(0,0,P_{1})}{(-M_{2},-M_{1},0)}
  \MOOJointRow{\{E\mathbin{\Vert} \sigma_{da}\}}{(n_{y},n_{x},0)}{-A}{0}{(0,0,P_{1})}{(M_{1},M_{2},0)}
  \MOOJointRow{\{E\mathbin{\Vert} \sigma_{db}\}}{(-n_{y},-n_{x},0)}{-A}{0}{(0,0,P_{1})}{(-M_{1},-M_{2},0)}
  \MOOJointRow{\{\Theta\mathbin{\Vert} C_{4z}^{+}\}}{(-n_{y},n_{x},0)}{A}{0}{(0,0,P_{1})}{(M_{1},-M_{2},0)}
  \MOOJointRow{\{\Theta\mathbin{\Vert} C_{4z}^{-}\}}{(n_{y},-n_{x},0)}{A}{0}{(0,0,P_{1})}{(-M_{1},M_{2},0)}
  \MOOJointRow{\{\Theta\mathbin{\Vert} \sigma_{y}\}}{(-n_{x},n_{y},0)}{-A}{0}{(0,0,P_{1})}{(M_{2},-M_{1},0)}
  \MOOJointRow{\{\Theta\mathbin{\Vert} \sigma_{x}\}}{(n_{x},-n_{y},0)}{-A}{0}{(0,0,P_{1})}{(-M_{2},M_{1},0)}
}
\MOOJointClass{8}{e}{\(G_{e}=\bigl\{\)\(\{E\mathbin{\Vert} E\}\),\allowbreak{} \(\{C_{2\perp}\Theta\mathbin{\Vert} \sigma_{da}\}\)\(\bigr\}\)}{
  \MOOJointRow{\{E\mathbin{\Vert} E\}}{(n_{x},-n_{x},n_{z})}{0}{B}{(-P_{2},P_{2},P_{1})}{(-M_{2},M_{2},M_{1})}
  \MOOJointRow{\{E\mathbin{\Vert} C_{2z}\}}{(-n_{x},n_{x},n_{z})}{0}{B}{(P_{2},-P_{2},P_{1})}{(M_{2},-M_{2},M_{1})}
  \MOOJointRow{\{E\mathbin{\Vert} \sigma_{da}\}}{(-n_{x},n_{x},-n_{z})}{0}{-B}{(-P_{2},P_{2},P_{1})}{(M_{2},-M_{2},-M_{1})}
  \MOOJointRow{\{E\mathbin{\Vert} \sigma_{db}\}}{(n_{x},-n_{x},-n_{z})}{0}{-B}{(P_{2},-P_{2},P_{1})}{(-M_{2},M_{2},-M_{1})}
  \MOOJointRow{\{\Theta\mathbin{\Vert} C_{4z}^{+}\}}{(n_{x},n_{x},n_{z})}{0}{-B}{(-P_{2},-P_{2},P_{1})}{(M_{2},M_{2},-M_{1})}
  \MOOJointRow{\{\Theta\mathbin{\Vert} C_{4z}^{-}\}}{(-n_{x},-n_{x},n_{z})}{0}{-B}{(P_{2},P_{2},P_{1})}{(-M_{2},-M_{2},-M_{1})}
  \MOOJointRow{\{\Theta\mathbin{\Vert} \sigma_{y}\}}{(-n_{x},-n_{x},-n_{z})}{0}{B}{(-P_{2},-P_{2},P_{1})}{(-M_{2},-M_{2},M_{1})}
  \MOOJointRow{\{\Theta\mathbin{\Vert} \sigma_{x}\}}{(n_{x},n_{x},-n_{z})}{0}{B}{(P_{2},P_{2},P_{1})}{(M_{2},M_{2},M_{1})}
}
\MOOJointClass{8}{f}{\(G_{f}=\bigl\{\)\(\{E\mathbin{\Vert} E\}\),\allowbreak{} \(\{C_{2\perp}\mathbin{\Vert} \sigma_{y}\}\)\(\bigr\}\)}{
  \MOOJointRow{\{E\mathbin{\Vert} E\}}{(n_{x},0,n_{z})}{0}{0}{(P_{2},0,P_{1})}{(0,M_{1},0)}
  \MOOJointRow{\{E\mathbin{\Vert} C_{2z}\}}{(-n_{x},0,n_{z})}{0}{0}{(-P_{2},0,P_{1})}{(0,-M_{1},0)}
  \MOOJointRow{\{E\mathbin{\Vert} \sigma_{da}\}}{(0,n_{x},-n_{z})}{0}{0}{(0,-P_{2},P_{1})}{(M_{1},0,0)}
  \MOOJointRow{\{E\mathbin{\Vert} \sigma_{db}\}}{(0,-n_{x},-n_{z})}{0}{0}{(0,P_{2},P_{1})}{(-M_{1},0,0)}
  \MOOJointRow{\{\Theta\mathbin{\Vert} C_{4z}^{+}\}}{(0,n_{x},n_{z})}{0}{0}{(0,P_{2},P_{1})}{(M_{1},0,0)}
  \MOOJointRow{\{\Theta\mathbin{\Vert} C_{4z}^{-}\}}{(0,-n_{x},n_{z})}{0}{0}{(0,-P_{2},P_{1})}{(-M_{1},0,0)}
  \MOOJointRow{\{\Theta\mathbin{\Vert} \sigma_{y}\}}{(-n_{x},0,-n_{z})}{0}{0}{(P_{2},0,P_{1})}{(0,-M_{1},0)}
  \MOOJointRow{\{\Theta\mathbin{\Vert} \sigma_{x}\}}{(n_{x},0,-n_{z})}{0}{0}{(-P_{2},0,P_{1})}{(0,M_{1},0)}
}
\MOOJointClass{16}{g}{\(G_{g}=\bigl\{\)\(\{E\mathbin{\Vert} E\}\)\(\bigr\}\)}{
  \MOOJointRow{\{E\mathbin{\Vert} E\}}{(n_{x},n_{y},n_{z})}{A}{B}{(P_{3},P_{2},P_{1})}{(M_{3},M_{2},M_{1})}
  \MOOJointRow{\{E\mathbin{\Vert} C_{2z}\}}{(-n_{x},-n_{y},n_{z})}{A}{B}{(-P_{3},-P_{2},P_{1})}{(-M_{3},-M_{2},M_{1})}
  \MOOJointRow{\{E\mathbin{\Vert} \sigma_{da}\}}{(n_{y},n_{x},-n_{z})}{-A}{-B}{(-P_{2},-P_{3},P_{1})}{(M_{2},M_{3},-M_{1})}
  \MOOJointRow{\{E\mathbin{\Vert} \sigma_{db}\}}{(-n_{y},-n_{x},-n_{z})}{-A}{-B}{(P_{2},P_{3},P_{1})}{(-M_{2},-M_{3},-M_{1})}
  \MOOJointRow{\{\Theta\mathbin{\Vert} C_{4z}^{+}\}}{(-n_{y},n_{x},n_{z})}{A}{-B}{(-P_{2},P_{3},P_{1})}{(M_{2},-M_{3},-M_{1})}
  \MOOJointRow{\{\Theta\mathbin{\Vert} C_{4z}^{-}\}}{(n_{y},-n_{x},n_{z})}{A}{-B}{(P_{2},-P_{3},P_{1})}{(-M_{2},M_{3},-M_{1})}
  \MOOJointRow{\{\Theta\mathbin{\Vert} \sigma_{y}\}}{(-n_{x},n_{y},-n_{z})}{-A}{B}{(P_{3},-P_{2},P_{1})}{(M_{3},-M_{2},M_{1})}
  \MOOJointRow{\{\Theta\mathbin{\Vert} \sigma_{x}\}}{(n_{x},-n_{y},-n_{z})}{-A}{B}{(-P_{3},P_{2},P_{1})}{(-M_{3},M_{2},M_{1})}
  \MOOJointRow{\{C_{2\perp}\Theta\mathbin{\Vert} E\}}{(-n_{x},-n_{y},-n_{z})}{A}{-B}{(P_{3},P_{2},P_{1})}{(-M_{3},-M_{2},-M_{1})}
  \MOOJointRow{\{C_{2\perp}\Theta\mathbin{\Vert} C_{2z}\}}{(n_{x},n_{y},-n_{z})}{A}{-B}{(-P_{3},-P_{2},P_{1})}{(M_{3},M_{2},-M_{1})}
  \MOOJointRow{\{C_{2\perp}\Theta\mathbin{\Vert} \sigma_{da}\}}{(-n_{y},-n_{x},n_{z})}{-A}{B}{(-P_{2},-P_{3},P_{1})}{(-M_{2},-M_{3},M_{1})}
  \MOOJointRow{\{C_{2\perp}\Theta\mathbin{\Vert} \sigma_{db}\}}{(n_{y},n_{x},n_{z})}{-A}{B}{(P_{2},P_{3},P_{1})}{(M_{2},M_{3},M_{1})}
  \MOOJointRow{\{C_{2\perp}\mathbin{\Vert} C_{4z}^{+}\}}{(n_{y},-n_{x},-n_{z})}{A}{B}{(-P_{2},P_{3},P_{1})}{(-M_{2},M_{3},M_{1})}
  \MOOJointRow{\{C_{2\perp}\mathbin{\Vert} C_{4z}^{-}\}}{(-n_{y},n_{x},-n_{z})}{A}{B}{(P_{2},-P_{3},P_{1})}{(M_{2},-M_{3},M_{1})}
  \MOOJointRow{\{C_{2\perp}\mathbin{\Vert} \sigma_{y}\}}{(n_{x},-n_{y},n_{z})}{-A}{-B}{(P_{3},-P_{2},P_{1})}{(-M_{3},M_{2},-M_{1})}
  \MOOJointRow{\{C_{2\perp}\mathbin{\Vert} \sigma_{x}\}}{(-n_{x},n_{y},n_{z})}{-A}{-B}{(-P_{3},P_{2},P_{1})}{(M_{3},-M_{2},-M_{1})}
}
\MOOJointEndTable

\MOOJointTable{Wyckoff MOOs and tensorial forms for \mbox{\texttt{99.1.2.3.L}}, \mbox{\texttt{100.1.2.3.L}}, \mbox{\texttt{101.1.2.3.L}}, \mbox{\texttt{102.1.2.3.L}}, \mbox{\texttt{103.1.2.3.L}}, \mbox{\texttt{104.1.2.3.L}}, \mbox{\texttt{105.1.2.3.L}}, \mbox{\texttt{106.1.2.3.L}}, \mbox{\texttt{107.1.2.2.L}}, \mbox{\texttt{108.1.2.2.L}}, \mbox{\texttt{109.1.2.2.L}}, \mbox{\texttt{110.1.2.2.L}}}{tab:magnetic-orientation-060,tab:moo-responses-060}
\MOOJointClass{2}{a}{\(G_{a}=\bigl\{\)\(\{E\mathbin{\Vert} E\}\),\allowbreak{} \(\{E\mathbin{\Vert} C_{2z}\}\),\allowbreak{} \(\{\Theta\mathbin{\Vert} C_{4z}^{+}\}\),\allowbreak{} \(\{\Theta\mathbin{\Vert} C_{4z}^{-}\}\),\allowbreak{} \(\{C_{2\perp}\Theta\mathbin{\Vert} \sigma_{y}\}\),\allowbreak{} \(\{C_{2\perp}\Theta\mathbin{\Vert} \sigma_{x}\}\),\allowbreak{} \(\{C_{2\perp}\mathbin{\Vert} \sigma_{db}\}\),\allowbreak{} \(\{C_{2\perp}\mathbin{\Vert} \sigma_{da}\}\)\(\bigr\}\)}{
  \MOOJointRow{\{E\mathbin{\Vert} E\}}{(0,0,1)}{0}{0}{(0,0,P_{1})}{(0,0,0)}
  \MOOJointRow{\{E\mathbin{\Vert} \sigma_{y}\}}{(0,0,-1)}{0}{0}{(0,0,P_{1})}{(0,0,0)}
}
\MOOJointClass{4}{b}{\(G_{b}=\bigl\{\)\(\{E\mathbin{\Vert} E\}\),\allowbreak{} \(\{E\mathbin{\Vert} \sigma_{y}\}\),\allowbreak{} \(\{C_{2\perp}\Theta\mathbin{\Vert} C_{2z}\}\),\allowbreak{} \(\{C_{2\perp}\Theta\mathbin{\Vert} \sigma_{x}\}\)\(\bigr\}\)}{
  \MOOJointRow{\{E\mathbin{\Vert} E\}}{(0,1,0)}{0}{0}{(0,0,P_{1})}{(0,M_{1},0)}
  \MOOJointRow{\{E\mathbin{\Vert} C_{2z}\}}{(0,-1,0)}{0}{0}{(0,0,P_{1})}{(0,-M_{1},0)}
  \MOOJointRow{\{\Theta\mathbin{\Vert} C_{4z}^{+}\}}{(-1,0,0)}{0}{0}{(0,0,P_{1})}{(M_{1},0,0)}
  \MOOJointRow{\{\Theta\mathbin{\Vert} C_{4z}^{-}\}}{(1,0,0)}{0}{0}{(0,0,P_{1})}{(-M_{1},0,0)}
}
\MOOJointClass{4}{c}{\(G_{c}=\bigl\{\)\(\{E\mathbin{\Vert} E\}\),\allowbreak{} \(\{\Theta\mathbin{\Vert} \sigma_{db}\}\),\allowbreak{} \(\{C_{2\perp}\Theta\mathbin{\Vert} C_{2z}\}\),\allowbreak{} \(\{C_{2\perp}\mathbin{\Vert} \sigma_{da}\}\)\(\bigr\}\)}{
  \MOOJointRow{\{E\mathbin{\Vert} E\}}{(1,-1,0)}{0}{0}{(0,0,P_{1})}{(M_{1},M_{1},0)}
  \MOOJointRow{\{E\mathbin{\Vert} C_{2z}\}}{(-1,1,0)}{0}{0}{(0,0,P_{1})}{(-M_{1},-M_{1},0)}
  \MOOJointRow{\{E\mathbin{\Vert} \sigma_{y}\}}{(-1,-1,0)}{0}{0}{(0,0,P_{1})}{(-M_{1},M_{1},0)}
  \MOOJointRow{\{E\mathbin{\Vert} \sigma_{x}\}}{(1,1,0)}{0}{0}{(0,0,P_{1})}{(M_{1},-M_{1},0)}
}
\MOOJointClass{8}{d}{\(G_{d}=\bigl\{\)\(\{E\mathbin{\Vert} E\}\),\allowbreak{} \(\{C_{2\perp}\Theta\mathbin{\Vert} C_{2z}\}\)\(\bigr\}\)}{
  \MOOJointRow{\{E\mathbin{\Vert} E\}}{(n_{x},n_{y},0)}{A}{0}{(0,0,P_{1})}{(M_{2},M_{1},0)}
  \MOOJointRow{\{E\mathbin{\Vert} C_{2z}\}}{(-n_{x},-n_{y},0)}{A}{0}{(0,0,P_{1})}{(-M_{2},-M_{1},0)}
  \MOOJointRow{\{E\mathbin{\Vert} \sigma_{y}\}}{(-n_{x},n_{y},0)}{-A}{0}{(0,0,P_{1})}{(-M_{2},M_{1},0)}
  \MOOJointRow{\{E\mathbin{\Vert} \sigma_{x}\}}{(n_{x},-n_{y},0)}{-A}{0}{(0,0,P_{1})}{(M_{2},-M_{1},0)}
  \MOOJointRow{\{\Theta\mathbin{\Vert} C_{4z}^{+}\}}{(-n_{y},n_{x},0)}{A}{0}{(0,0,P_{1})}{(M_{1},-M_{2},0)}
  \MOOJointRow{\{\Theta\mathbin{\Vert} C_{4z}^{-}\}}{(n_{y},-n_{x},0)}{A}{0}{(0,0,P_{1})}{(-M_{1},M_{2},0)}
  \MOOJointRow{\{\Theta\mathbin{\Vert} \sigma_{db}\}}{(-n_{y},-n_{x},0)}{-A}{0}{(0,0,P_{1})}{(M_{1},M_{2},0)}
  \MOOJointRow{\{\Theta\mathbin{\Vert} \sigma_{da}\}}{(n_{y},n_{x},0)}{-A}{0}{(0,0,P_{1})}{(-M_{1},-M_{2},0)}
}
\MOOJointClass{8}{e}{\(G_{e}=\bigl\{\)\(\{E\mathbin{\Vert} E\}\),\allowbreak{} \(\{C_{2\perp}\Theta\mathbin{\Vert} \sigma_{y}\}\)\(\bigr\}\)}{
  \MOOJointRow{\{E\mathbin{\Vert} E\}}{(n_{x},0,n_{z})}{0}{B}{(P_{2},0,P_{1})}{(M_{2},0,M_{1})}
  \MOOJointRow{\{E\mathbin{\Vert} C_{2z}\}}{(-n_{x},0,n_{z})}{0}{B}{(-P_{2},0,P_{1})}{(-M_{2},0,M_{1})}
  \MOOJointRow{\{E\mathbin{\Vert} \sigma_{y}\}}{(-n_{x},0,-n_{z})}{0}{-B}{(P_{2},0,P_{1})}{(-M_{2},0,-M_{1})}
  \MOOJointRow{\{E\mathbin{\Vert} \sigma_{x}\}}{(n_{x},0,-n_{z})}{0}{-B}{(-P_{2},0,P_{1})}{(M_{2},0,-M_{1})}
  \MOOJointRow{\{\Theta\mathbin{\Vert} C_{4z}^{+}\}}{(0,n_{x},n_{z})}{0}{-B}{(0,P_{2},P_{1})}{(0,-M_{2},-M_{1})}
  \MOOJointRow{\{\Theta\mathbin{\Vert} C_{4z}^{-}\}}{(0,-n_{x},n_{z})}{0}{-B}{(0,-P_{2},P_{1})}{(0,M_{2},-M_{1})}
  \MOOJointRow{\{\Theta\mathbin{\Vert} \sigma_{db}\}}{(0,-n_{x},-n_{z})}{0}{B}{(0,P_{2},P_{1})}{(0,M_{2},M_{1})}
  \MOOJointRow{\{\Theta\mathbin{\Vert} \sigma_{da}\}}{(0,n_{x},-n_{z})}{0}{B}{(0,-P_{2},P_{1})}{(0,-M_{2},M_{1})}
}
\MOOJointClass{8}{f}{\(G_{f}=\bigl\{\)\(\{E\mathbin{\Vert} E\}\),\allowbreak{} \(\{C_{2\perp}\mathbin{\Vert} \sigma_{db}\}\)\(\bigr\}\)}{
  \MOOJointRow{\{E\mathbin{\Vert} E\}}{(n_{x},n_{x},n_{z})}{0}{0}{(P_{2},P_{2},P_{1})}{(-M_{1},M_{1},0)}
  \MOOJointRow{\{E\mathbin{\Vert} C_{2z}\}}{(-n_{x},-n_{x},n_{z})}{0}{0}{(-P_{2},-P_{2},P_{1})}{(M_{1},-M_{1},0)}
  \MOOJointRow{\{E\mathbin{\Vert} \sigma_{y}\}}{(-n_{x},n_{x},-n_{z})}{0}{0}{(P_{2},-P_{2},P_{1})}{(M_{1},M_{1},0)}
  \MOOJointRow{\{E\mathbin{\Vert} \sigma_{x}\}}{(n_{x},-n_{x},-n_{z})}{0}{0}{(-P_{2},P_{2},P_{1})}{(-M_{1},-M_{1},0)}
  \MOOJointRow{\{\Theta\mathbin{\Vert} C_{4z}^{+}\}}{(-n_{x},n_{x},n_{z})}{0}{0}{(-P_{2},P_{2},P_{1})}{(M_{1},M_{1},0)}
  \MOOJointRow{\{\Theta\mathbin{\Vert} C_{4z}^{-}\}}{(n_{x},-n_{x},n_{z})}{0}{0}{(P_{2},-P_{2},P_{1})}{(-M_{1},-M_{1},0)}
  \MOOJointRow{\{\Theta\mathbin{\Vert} \sigma_{db}\}}{(-n_{x},-n_{x},-n_{z})}{0}{0}{(P_{2},P_{2},P_{1})}{(M_{1},-M_{1},0)}
  \MOOJointRow{\{\Theta\mathbin{\Vert} \sigma_{da}\}}{(n_{x},n_{x},-n_{z})}{0}{0}{(-P_{2},-P_{2},P_{1})}{(-M_{1},M_{1},0)}
}
\MOOJointClass{16}{g}{\(G_{g}=\bigl\{\)\(\{E\mathbin{\Vert} E\}\)\(\bigr\}\)}{
  \MOOJointRow{\{E\mathbin{\Vert} E\}}{(n_{x},n_{y},n_{z})}{A}{B}{(P_{3},P_{2},P_{1})}{(M_{3},M_{2},M_{1})}
  \MOOJointRow{\{E\mathbin{\Vert} C_{2z}\}}{(-n_{x},-n_{y},n_{z})}{A}{B}{(-P_{3},-P_{2},P_{1})}{(-M_{3},-M_{2},M_{1})}
  \MOOJointRow{\{E\mathbin{\Vert} \sigma_{y}\}}{(-n_{x},n_{y},-n_{z})}{-A}{-B}{(P_{3},-P_{2},P_{1})}{(-M_{3},M_{2},-M_{1})}
  \MOOJointRow{\{E\mathbin{\Vert} \sigma_{x}\}}{(n_{x},-n_{y},-n_{z})}{-A}{-B}{(-P_{3},P_{2},P_{1})}{(M_{3},-M_{2},-M_{1})}
  \MOOJointRow{\{\Theta\mathbin{\Vert} C_{4z}^{+}\}}{(-n_{y},n_{x},n_{z})}{A}{-B}{(-P_{2},P_{3},P_{1})}{(M_{2},-M_{3},-M_{1})}
  \MOOJointRow{\{\Theta\mathbin{\Vert} C_{4z}^{-}\}}{(n_{y},-n_{x},n_{z})}{A}{-B}{(P_{2},-P_{3},P_{1})}{(-M_{2},M_{3},-M_{1})}
  \MOOJointRow{\{\Theta\mathbin{\Vert} \sigma_{db}\}}{(-n_{y},-n_{x},-n_{z})}{-A}{B}{(P_{2},P_{3},P_{1})}{(M_{2},M_{3},M_{1})}
  \MOOJointRow{\{\Theta\mathbin{\Vert} \sigma_{da}\}}{(n_{y},n_{x},-n_{z})}{-A}{B}{(-P_{2},-P_{3},P_{1})}{(-M_{2},-M_{3},M_{1})}
  \MOOJointRow{\{C_{2\perp}\Theta\mathbin{\Vert} E\}}{(-n_{x},-n_{y},-n_{z})}{A}{-B}{(P_{3},P_{2},P_{1})}{(-M_{3},-M_{2},-M_{1})}
  \MOOJointRow{\{C_{2\perp}\Theta\mathbin{\Vert} C_{2z}\}}{(n_{x},n_{y},-n_{z})}{A}{-B}{(-P_{3},-P_{2},P_{1})}{(M_{3},M_{2},-M_{1})}
  \MOOJointRow{\{C_{2\perp}\Theta\mathbin{\Vert} \sigma_{y}\}}{(n_{x},-n_{y},n_{z})}{-A}{B}{(P_{3},-P_{2},P_{1})}{(M_{3},-M_{2},M_{1})}
  \MOOJointRow{\{C_{2\perp}\Theta\mathbin{\Vert} \sigma_{x}\}}{(-n_{x},n_{y},n_{z})}{-A}{B}{(-P_{3},P_{2},P_{1})}{(-M_{3},M_{2},M_{1})}
  \MOOJointRow{\{C_{2\perp}\mathbin{\Vert} C_{4z}^{+}\}}{(n_{y},-n_{x},-n_{z})}{A}{B}{(-P_{2},P_{3},P_{1})}{(-M_{2},M_{3},M_{1})}
  \MOOJointRow{\{C_{2\perp}\mathbin{\Vert} C_{4z}^{-}\}}{(-n_{y},n_{x},-n_{z})}{A}{B}{(P_{2},-P_{3},P_{1})}{(M_{2},-M_{3},M_{1})}
  \MOOJointRow{\{C_{2\perp}\mathbin{\Vert} \sigma_{db}\}}{(n_{y},n_{x},n_{z})}{-A}{-B}{(P_{2},P_{3},P_{1})}{(-M_{2},-M_{3},-M_{1})}
  \MOOJointRow{\{C_{2\perp}\mathbin{\Vert} \sigma_{da}\}}{(-n_{y},-n_{x},n_{z})}{-A}{-B}{(-P_{2},-P_{3},P_{1})}{(M_{2},M_{3},-M_{1})}
}
\MOOJointEndTable

\MOOJointTable{Wyckoff MOOs and tensorial forms for \mbox{\texttt{99.2.1.1.L}}, \mbox{\texttt{99.2.1.2.L}}, \mbox{\texttt{99.2.1.3.L}}, \mbox{\texttt{99.2.1.4.L}}, \mbox{\texttt{99.2.1.5.L}}, \mbox{\texttt{99.2.1.6.L}}, \mbox{\texttt{99.2.1.7.L}}, \mbox{\texttt{99.2.1.8.L}}, \mbox{\texttt{100.2.1.1.L}}, \mbox{\texttt{100.2.1.2.L}}, \mbox{\texttt{100.2.1.3.L}}, \mbox{\texttt{100.2.1.4.L}}, \mbox{\texttt{101.2.1.1.L}}, \mbox{\texttt{101.2.1.2.L}}, \mbox{\texttt{102.2.1.1.L}}, \mbox{\texttt{102.2.1.2.L}}, \mbox{\texttt{103.2.1.1.L}}, \mbox{\texttt{103.2.1.2.L}}, \mbox{\texttt{105.2.1.1.L}}, \mbox{\texttt{105.2.1.2.L}}, \mbox{\texttt{107.2.1.1.L}}, \mbox{\texttt{107.2.1.2.L}}, \mbox{\texttt{107.2.1.3.L}}, \mbox{\texttt{107.2.1.4.L}}, \mbox{\texttt{108.2.1.1.L}}, \mbox{\texttt{108.2.1.2.L}}, \mbox{\texttt{108.2.1.3.L}}, \mbox{\texttt{108.2.1.4.L}}}{tab:magnetic-orientation-061,tab:moo-responses-061}
\MOOJointClass{2}{a}{\(G_{a}=\bigl\{\)\(\{E\mathbin{\Vert} E\}\),\allowbreak{} \(\{E\mathbin{\Vert} C_{2z}\}\),\allowbreak{} \(\{E\mathbin{\Vert} C_{4z}^{+}\}\),\allowbreak{} \(\{E\mathbin{\Vert} C_{4z}^{-}\}\),\allowbreak{} \(\{\Theta\mathbin{\Vert} E\}\),\allowbreak{} \(\{\Theta\mathbin{\Vert} C_{2z}\}\),\allowbreak{} \(\{\Theta\mathbin{\Vert} C_{4z}^{+}\}\),\allowbreak{} \(\{\Theta\mathbin{\Vert} C_{4z}^{-}\}\),\allowbreak{} \(\{C_{2\perp}\Theta\mathbin{\Vert} \sigma_{y}\}\),\allowbreak{} \(\{C_{2\perp}\Theta\mathbin{\Vert} \sigma_{x}\}\),\allowbreak{} \(\{C_{2\perp}\Theta\mathbin{\Vert} \sigma_{da}\}\),\allowbreak{} \(\{C_{2\perp}\Theta\mathbin{\Vert} \sigma_{db}\}\),\allowbreak{} \(\{C_{2\perp}\mathbin{\Vert} \sigma_{y}\}\),\allowbreak{} \(\{C_{2\perp}\mathbin{\Vert} \sigma_{x}\}\),\allowbreak{} \(\{C_{2\perp}\mathbin{\Vert} \sigma_{da}\}\),\allowbreak{} \(\{C_{2\perp}\mathbin{\Vert} \sigma_{db}\}\)\(\bigr\}\)}{
  \MOOJointRow{\{E\mathbin{\Vert} E\}}{(0,0,1)}{0}{0}{(0,0,P_{1})}{(0,0,0)}
  \MOOJointRow{\{E\mathbin{\Vert} \sigma_{y}\}}{(0,0,-1)}{0}{0}{(0,0,P_{1})}{(0,0,0)}
}
\MOOJointClass{4}{b}{\(G_{b}=\bigl\{\)\(\{E\mathbin{\Vert} E\}\),\allowbreak{} \(\{E\mathbin{\Vert} \sigma_{y}\}\),\allowbreak{} \(\{\Theta\mathbin{\Vert} E\}\),\allowbreak{} \(\{\Theta\mathbin{\Vert} \sigma_{y}\}\),\allowbreak{} \(\{C_{2\perp}\Theta\mathbin{\Vert} C_{2z}\}\),\allowbreak{} \(\{C_{2\perp}\Theta\mathbin{\Vert} \sigma_{x}\}\),\allowbreak{} \(\{C_{2\perp}\mathbin{\Vert} C_{2z}\}\),\allowbreak{} \(\{C_{2\perp}\mathbin{\Vert} \sigma_{x}\}\)\(\bigr\}\)}{
  \MOOJointRow{\{E\mathbin{\Vert} E\}}{(0,1,0)}{0}{0}{(0,0,P_{1})}{(0,0,0)}
  \MOOJointRow{\{E\mathbin{\Vert} C_{2z}\}}{(0,-1,0)}{0}{0}{(0,0,P_{1})}{(0,0,0)}
  \MOOJointRow{\{E\mathbin{\Vert} C_{4z}^{+}\}}{(-1,0,0)}{0}{0}{(0,0,P_{1})}{(0,0,0)}
  \MOOJointRow{\{E\mathbin{\Vert} C_{4z}^{-}\}}{(1,0,0)}{0}{0}{(0,0,P_{1})}{(0,0,0)}
}
\MOOJointClass{4}{c}{\(G_{c}=\bigl\{\)\(\{E\mathbin{\Vert} E\}\),\allowbreak{} \(\{E\mathbin{\Vert} \sigma_{db}\}\),\allowbreak{} \(\{\Theta\mathbin{\Vert} E\}\),\allowbreak{} \(\{\Theta\mathbin{\Vert} \sigma_{db}\}\),\allowbreak{} \(\{C_{2\perp}\Theta\mathbin{\Vert} C_{2z}\}\),\allowbreak{} \(\{C_{2\perp}\Theta\mathbin{\Vert} \sigma_{da}\}\),\allowbreak{} \(\{C_{2\perp}\mathbin{\Vert} C_{2z}\}\),\allowbreak{} \(\{C_{2\perp}\mathbin{\Vert} \sigma_{da}\}\)\(\bigr\}\)}{
  \MOOJointRow{\{E\mathbin{\Vert} E\}}{(1,-1,0)}{0}{0}{(0,0,P_{1})}{(0,0,0)}
  \MOOJointRow{\{E\mathbin{\Vert} C_{2z}\}}{(-1,1,0)}{0}{0}{(0,0,P_{1})}{(0,0,0)}
  \MOOJointRow{\{E\mathbin{\Vert} C_{4z}^{+}\}}{(1,1,0)}{0}{0}{(0,0,P_{1})}{(0,0,0)}
  \MOOJointRow{\{E\mathbin{\Vert} C_{4z}^{-}\}}{(-1,-1,0)}{0}{0}{(0,0,P_{1})}{(0,0,0)}
}
\MOOJointClass{8}{d}{\(G_{d}=\bigl\{\)\(\{E\mathbin{\Vert} E\}\),\allowbreak{} \(\{\Theta\mathbin{\Vert} E\}\),\allowbreak{} \(\{C_{2\perp}\Theta\mathbin{\Vert} C_{2z}\}\),\allowbreak{} \(\{C_{2\perp}\mathbin{\Vert} C_{2z}\}\)\(\bigr\}\)}{
  \MOOJointRow{\{E\mathbin{\Vert} E\}}{(n_{x},n_{y},0)}{A}{0}{(0,0,P_{1})}{(0,0,0)}
  \MOOJointRow{\{E\mathbin{\Vert} C_{2z}\}}{(-n_{x},-n_{y},0)}{A}{0}{(0,0,P_{1})}{(0,0,0)}
  \MOOJointRow{\{E\mathbin{\Vert} C_{4z}^{+}\}}{(-n_{y},n_{x},0)}{A}{0}{(0,0,P_{1})}{(0,0,0)}
  \MOOJointRow{\{E\mathbin{\Vert} C_{4z}^{-}\}}{(n_{y},-n_{x},0)}{A}{0}{(0,0,P_{1})}{(0,0,0)}
  \MOOJointRow{\{E\mathbin{\Vert} \sigma_{y}\}}{(-n_{x},n_{y},0)}{-A}{0}{(0,0,P_{1})}{(0,0,0)}
  \MOOJointRow{\{E\mathbin{\Vert} \sigma_{x}\}}{(n_{x},-n_{y},0)}{-A}{0}{(0,0,P_{1})}{(0,0,0)}
  \MOOJointRow{\{E\mathbin{\Vert} \sigma_{da}\}}{(n_{y},n_{x},0)}{-A}{0}{(0,0,P_{1})}{(0,0,0)}
  \MOOJointRow{\{E\mathbin{\Vert} \sigma_{db}\}}{(-n_{y},-n_{x},0)}{-A}{0}{(0,0,P_{1})}{(0,0,0)}
}
\MOOJointClass{8}{e}{\(G_{e}=\bigl\{\)\(\{E\mathbin{\Vert} E\}\),\allowbreak{} \(\{\Theta\mathbin{\Vert} E\}\),\allowbreak{} \(\{C_{2\perp}\Theta\mathbin{\Vert} \sigma_{y}\}\),\allowbreak{} \(\{C_{2\perp}\mathbin{\Vert} \sigma_{y}\}\)\(\bigr\}\)}{
  \MOOJointRow{\{E\mathbin{\Vert} E\}}{(n_{x},0,n_{z})}{0}{0}{(P_{2},0,P_{1})}{(0,0,0)}
  \MOOJointRow{\{E\mathbin{\Vert} C_{2z}\}}{(-n_{x},0,n_{z})}{0}{0}{(-P_{2},0,P_{1})}{(0,0,0)}
  \MOOJointRow{\{E\mathbin{\Vert} C_{4z}^{+}\}}{(0,n_{x},n_{z})}{0}{0}{(0,P_{2},P_{1})}{(0,0,0)}
  \MOOJointRow{\{E\mathbin{\Vert} C_{4z}^{-}\}}{(0,-n_{x},n_{z})}{0}{0}{(0,-P_{2},P_{1})}{(0,0,0)}
  \MOOJointRow{\{E\mathbin{\Vert} \sigma_{y}\}}{(-n_{x},0,-n_{z})}{0}{0}{(P_{2},0,P_{1})}{(0,0,0)}
  \MOOJointRow{\{E\mathbin{\Vert} \sigma_{x}\}}{(n_{x},0,-n_{z})}{0}{0}{(-P_{2},0,P_{1})}{(0,0,0)}
  \MOOJointRow{\{E\mathbin{\Vert} \sigma_{da}\}}{(0,n_{x},-n_{z})}{0}{0}{(0,-P_{2},P_{1})}{(0,0,0)}
  \MOOJointRow{\{E\mathbin{\Vert} \sigma_{db}\}}{(0,-n_{x},-n_{z})}{0}{0}{(0,P_{2},P_{1})}{(0,0,0)}
}
\MOOJointClass{8}{f}{\(G_{f}=\bigl\{\)\(\{E\mathbin{\Vert} E\}\),\allowbreak{} \(\{\Theta\mathbin{\Vert} E\}\),\allowbreak{} \(\{C_{2\perp}\Theta\mathbin{\Vert} \sigma_{db}\}\),\allowbreak{} \(\{C_{2\perp}\mathbin{\Vert} \sigma_{db}\}\)\(\bigr\}\)}{
  \MOOJointRow{\{E\mathbin{\Vert} E\}}{(n_{x},n_{x},n_{z})}{0}{0}{(P_{2},P_{2},P_{1})}{(0,0,0)}
  \MOOJointRow{\{E\mathbin{\Vert} C_{2z}\}}{(-n_{x},-n_{x},n_{z})}{0}{0}{(-P_{2},-P_{2},P_{1})}{(0,0,0)}
  \MOOJointRow{\{E\mathbin{\Vert} C_{4z}^{+}\}}{(-n_{x},n_{x},n_{z})}{0}{0}{(-P_{2},P_{2},P_{1})}{(0,0,0)}
  \MOOJointRow{\{E\mathbin{\Vert} C_{4z}^{-}\}}{(n_{x},-n_{x},n_{z})}{0}{0}{(P_{2},-P_{2},P_{1})}{(0,0,0)}
  \MOOJointRow{\{E\mathbin{\Vert} \sigma_{y}\}}{(-n_{x},n_{x},-n_{z})}{0}{0}{(P_{2},-P_{2},P_{1})}{(0,0,0)}
  \MOOJointRow{\{E\mathbin{\Vert} \sigma_{x}\}}{(n_{x},-n_{x},-n_{z})}{0}{0}{(-P_{2},P_{2},P_{1})}{(0,0,0)}
  \MOOJointRow{\{E\mathbin{\Vert} \sigma_{da}\}}{(n_{x},n_{x},-n_{z})}{0}{0}{(-P_{2},-P_{2},P_{1})}{(0,0,0)}
  \MOOJointRow{\{E\mathbin{\Vert} \sigma_{db}\}}{(-n_{x},-n_{x},-n_{z})}{0}{0}{(P_{2},P_{2},P_{1})}{(0,0,0)}
}
\MOOJointClass{16}{g}{\(G_{g}=\bigl\{\)\(\{E\mathbin{\Vert} E\}\),\allowbreak{} \(\{\Theta\mathbin{\Vert} E\}\)\(\bigr\}\)}{
  \MOOJointRow{\{E\mathbin{\Vert} E\}}{(n_{x},n_{y},n_{z})}{A}{0}{(P_{3},P_{2},P_{1})}{(0,0,0)}
  \MOOJointRow{\{E\mathbin{\Vert} C_{2z}\}}{(-n_{x},-n_{y},n_{z})}{A}{0}{(-P_{3},-P_{2},P_{1})}{(0,0,0)}
  \MOOJointRow{\{E\mathbin{\Vert} C_{4z}^{+}\}}{(-n_{y},n_{x},n_{z})}{A}{0}{(-P_{2},P_{3},P_{1})}{(0,0,0)}
  \MOOJointRow{\{E\mathbin{\Vert} C_{4z}^{-}\}}{(n_{y},-n_{x},n_{z})}{A}{0}{(P_{2},-P_{3},P_{1})}{(0,0,0)}
  \MOOJointRow{\{E\mathbin{\Vert} \sigma_{y}\}}{(-n_{x},n_{y},-n_{z})}{-A}{0}{(P_{3},-P_{2},P_{1})}{(0,0,0)}
  \MOOJointRow{\{E\mathbin{\Vert} \sigma_{x}\}}{(n_{x},-n_{y},-n_{z})}{-A}{0}{(-P_{3},P_{2},P_{1})}{(0,0,0)}
  \MOOJointRow{\{E\mathbin{\Vert} \sigma_{da}\}}{(n_{y},n_{x},-n_{z})}{-A}{0}{(-P_{2},-P_{3},P_{1})}{(0,0,0)}
  \MOOJointRow{\{E\mathbin{\Vert} \sigma_{db}\}}{(-n_{y},-n_{x},-n_{z})}{-A}{0}{(P_{2},P_{3},P_{1})}{(0,0,0)}
  \MOOJointRow{\{C_{2\perp}\Theta\mathbin{\Vert} E\}}{(-n_{x},-n_{y},-n_{z})}{A}{0}{(P_{3},P_{2},P_{1})}{(0,0,0)}
  \MOOJointRow{\{C_{2\perp}\Theta\mathbin{\Vert} C_{2z}\}}{(n_{x},n_{y},-n_{z})}{A}{0}{(-P_{3},-P_{2},P_{1})}{(0,0,0)}
  \MOOJointRow{\{C_{2\perp}\Theta\mathbin{\Vert} C_{4z}^{+}\}}{(n_{y},-n_{x},-n_{z})}{A}{0}{(-P_{2},P_{3},P_{1})}{(0,0,0)}
  \MOOJointRow{\{C_{2\perp}\Theta\mathbin{\Vert} C_{4z}^{-}\}}{(-n_{y},n_{x},-n_{z})}{A}{0}{(P_{2},-P_{3},P_{1})}{(0,0,0)}
  \MOOJointRow{\{C_{2\perp}\Theta\mathbin{\Vert} \sigma_{y}\}}{(n_{x},-n_{y},n_{z})}{-A}{0}{(P_{3},-P_{2},P_{1})}{(0,0,0)}
  \MOOJointRow{\{C_{2\perp}\Theta\mathbin{\Vert} \sigma_{x}\}}{(-n_{x},n_{y},n_{z})}{-A}{0}{(-P_{3},P_{2},P_{1})}{(0,0,0)}
  \MOOJointRow{\{C_{2\perp}\Theta\mathbin{\Vert} \sigma_{da}\}}{(-n_{y},-n_{x},n_{z})}{-A}{0}{(-P_{2},-P_{3},P_{1})}{(0,0,0)}
  \MOOJointRow{\{C_{2\perp}\Theta\mathbin{\Vert} \sigma_{db}\}}{(n_{y},n_{x},n_{z})}{-A}{0}{(P_{2},P_{3},P_{1})}{(0,0,0)}
}
\MOOJointEndTable

\MOOJointTable{Wyckoff MOOs and tensorial forms for \mbox{\texttt{111.1.1.1.L}}, \mbox{\texttt{112.1.1.1.L}}, \mbox{\texttt{113.1.1.1.L}}, \mbox{\texttt{114.1.1.1.L}}, \mbox{\texttt{121.1.1.1.L}}, \mbox{\texttt{122.1.1.1.L}}}{tab:magnetic-orientation-062,tab:moo-responses-062}
\MOOJointClass{2}{a}{\(G_{a}=\bigl\{\)\(\{E\mathbin{\Vert} E\}\),\allowbreak{} \(\{E\mathbin{\Vert} C_{2z}\}\),\allowbreak{} \(\{E\mathbin{\Vert} S_{4z}^{-}\}\),\allowbreak{} \(\{E\mathbin{\Vert} S_{4z}^{+}\}\),\allowbreak{} \(\{C_{2\perp}\Theta\mathbin{\Vert} C_{2y}\}\),\allowbreak{} \(\{C_{2\perp}\Theta\mathbin{\Vert} C_{2x}\}\),\allowbreak{} \(\{C_{2\perp}\Theta\mathbin{\Vert} \sigma_{da}\}\),\allowbreak{} \(\{C_{2\perp}\Theta\mathbin{\Vert} \sigma_{db}\}\)\(\bigr\}\)}{
  \MOOJointRow{\{E\mathbin{\Vert} E\}}{(0,0,1)}{0}{0}{(0,0,0)}{(0,0,M_{1})}
  \MOOJointRow{\{E\mathbin{\Vert} C_{2y}\}}{(0,0,-1)}{0}{0}{(0,0,0)}{(0,0,-M_{1})}
}
\MOOJointClass{4}{b}{\(G_{b}=\bigl\{\)\(\{E\mathbin{\Vert} E\}\),\allowbreak{} \(\{E\mathbin{\Vert} C_{2y}\}\),\allowbreak{} \(\{C_{2\perp}\Theta\mathbin{\Vert} C_{2z}\}\),\allowbreak{} \(\{C_{2\perp}\Theta\mathbin{\Vert} C_{2x}\}\)\(\bigr\}\)}{
  \MOOJointRow{\{E\mathbin{\Vert} E\}}{(0,1,0)}{A}{0}{(0,0,0)}{(0,M_{1},0)}
  \MOOJointRow{\{E\mathbin{\Vert} C_{2z}\}}{(0,-1,0)}{A}{0}{(0,0,0)}{(0,-M_{1},0)}
  \MOOJointRow{\{E\mathbin{\Vert} S_{4z}^{-}\}}{(-1,0,0)}{-A}{0}{(0,0,0)}{(-M_{1},0,0)}
  \MOOJointRow{\{E\mathbin{\Vert} S_{4z}^{+}\}}{(1,0,0)}{-A}{0}{(0,0,0)}{(M_{1},0,0)}
}
\MOOJointClass{4}{c}{\(G_{c}=\bigl\{\)\(\{E\mathbin{\Vert} E\}\),\allowbreak{} \(\{E\mathbin{\Vert} \sigma_{db}\}\),\allowbreak{} \(\{C_{2\perp}\Theta\mathbin{\Vert} C_{2z}\}\),\allowbreak{} \(\{C_{2\perp}\Theta\mathbin{\Vert} \sigma_{da}\}\)\(\bigr\}\)}{
  \MOOJointRow{\{E\mathbin{\Vert} E\}}{(1,-1,0)}{0}{0}{(0,0,P_{1})}{(-M_{1},M_{1},0)}
  \MOOJointRow{\{E\mathbin{\Vert} C_{2z}\}}{(-1,1,0)}{0}{0}{(0,0,P_{1})}{(M_{1},-M_{1},0)}
  \MOOJointRow{\{E\mathbin{\Vert} S_{4z}^{-}\}}{(1,1,0)}{0}{0}{(0,0,-P_{1})}{(-M_{1},-M_{1},0)}
  \MOOJointRow{\{E\mathbin{\Vert} S_{4z}^{+}\}}{(-1,-1,0)}{0}{0}{(0,0,-P_{1})}{(M_{1},M_{1},0)}
}
\MOOJointClass{8}{d}{\(G_{d}=\bigl\{\)\(\{E\mathbin{\Vert} E\}\),\allowbreak{} \(\{C_{2\perp}\Theta\mathbin{\Vert} C_{2z}\}\)\(\bigr\}\)}{
  \MOOJointRow{\{E\mathbin{\Vert} E\}}{(n_{x},n_{y},0)}{A}{0}{(0,0,P_{1})}{(M_{2},M_{1},0)}
  \MOOJointRow{\{E\mathbin{\Vert} C_{2z}\}}{(-n_{x},-n_{y},0)}{A}{0}{(0,0,P_{1})}{(-M_{2},-M_{1},0)}
  \MOOJointRow{\{E\mathbin{\Vert} S_{4z}^{-}\}}{(-n_{y},n_{x},0)}{-A}{0}{(0,0,-P_{1})}{(-M_{1},M_{2},0)}
  \MOOJointRow{\{E\mathbin{\Vert} S_{4z}^{+}\}}{(n_{y},-n_{x},0)}{-A}{0}{(0,0,-P_{1})}{(M_{1},-M_{2},0)}
  \MOOJointRow{\{E\mathbin{\Vert} C_{2y}\}}{(-n_{x},n_{y},0)}{A}{0}{(0,0,-P_{1})}{(-M_{2},M_{1},0)}
  \MOOJointRow{\{E\mathbin{\Vert} C_{2x}\}}{(n_{x},-n_{y},0)}{A}{0}{(0,0,-P_{1})}{(M_{2},-M_{1},0)}
  \MOOJointRow{\{E\mathbin{\Vert} \sigma_{da}\}}{(n_{y},n_{x},0)}{-A}{0}{(0,0,P_{1})}{(M_{1},M_{2},0)}
  \MOOJointRow{\{E\mathbin{\Vert} \sigma_{db}\}}{(-n_{y},-n_{x},0)}{-A}{0}{(0,0,P_{1})}{(-M_{1},-M_{2},0)}
}
\MOOJointClass{8}{e}{\(G_{e}=\bigl\{\)\(\{E\mathbin{\Vert} E\}\),\allowbreak{} \(\{C_{2\perp}\Theta\mathbin{\Vert} C_{2y}\}\)\(\bigr\}\)}{
  \MOOJointRow{\{E\mathbin{\Vert} E\}}{(n_{x},0,n_{z})}{A}{0}{(0,P_{1},0)}{(M_{2},0,M_{1})}
  \MOOJointRow{\{E\mathbin{\Vert} C_{2z}\}}{(-n_{x},0,n_{z})}{A}{0}{(0,-P_{1},0)}{(-M_{2},0,M_{1})}
  \MOOJointRow{\{E\mathbin{\Vert} S_{4z}^{-}\}}{(0,n_{x},n_{z})}{-A}{0}{(P_{1},0,0)}{(0,M_{2},M_{1})}
  \MOOJointRow{\{E\mathbin{\Vert} S_{4z}^{+}\}}{(0,-n_{x},n_{z})}{-A}{0}{(-P_{1},0,0)}{(0,-M_{2},M_{1})}
  \MOOJointRow{\{E\mathbin{\Vert} C_{2y}\}}{(-n_{x},0,-n_{z})}{A}{0}{(0,P_{1},0)}{(-M_{2},0,-M_{1})}
  \MOOJointRow{\{E\mathbin{\Vert} C_{2x}\}}{(n_{x},0,-n_{z})}{A}{0}{(0,-P_{1},0)}{(M_{2},0,-M_{1})}
  \MOOJointRow{\{E\mathbin{\Vert} \sigma_{da}\}}{(0,n_{x},-n_{z})}{-A}{0}{(-P_{1},0,0)}{(0,M_{2},-M_{1})}
  \MOOJointRow{\{E\mathbin{\Vert} \sigma_{db}\}}{(0,-n_{x},-n_{z})}{-A}{0}{(P_{1},0,0)}{(0,-M_{2},-M_{1})}
}
\MOOJointClass{8}{f}{\(G_{f}=\bigl\{\)\(\{E\mathbin{\Vert} E\}\),\allowbreak{} \(\{C_{2\perp}\Theta\mathbin{\Vert} \sigma_{db}\}\)\(\bigr\}\)}{
  \MOOJointRow{\{E\mathbin{\Vert} E\}}{(n_{x},n_{x},n_{z})}{0}{B}{(P_{2},P_{2},P_{1})}{(M_{2},M_{2},M_{1})}
  \MOOJointRow{\{E\mathbin{\Vert} C_{2z}\}}{(-n_{x},-n_{x},n_{z})}{0}{B}{(-P_{2},-P_{2},P_{1})}{(-M_{2},-M_{2},M_{1})}
  \MOOJointRow{\{E\mathbin{\Vert} S_{4z}^{-}\}}{(-n_{x},n_{x},n_{z})}{0}{-B}{(P_{2},-P_{2},-P_{1})}{(-M_{2},M_{2},M_{1})}
  \MOOJointRow{\{E\mathbin{\Vert} S_{4z}^{+}\}}{(n_{x},-n_{x},n_{z})}{0}{-B}{(-P_{2},P_{2},-P_{1})}{(M_{2},-M_{2},M_{1})}
  \MOOJointRow{\{E\mathbin{\Vert} C_{2y}\}}{(-n_{x},n_{x},-n_{z})}{0}{B}{(-P_{2},P_{2},-P_{1})}{(-M_{2},M_{2},-M_{1})}
  \MOOJointRow{\{E\mathbin{\Vert} C_{2x}\}}{(n_{x},-n_{x},-n_{z})}{0}{B}{(P_{2},-P_{2},-P_{1})}{(M_{2},-M_{2},-M_{1})}
  \MOOJointRow{\{E\mathbin{\Vert} \sigma_{da}\}}{(n_{x},n_{x},-n_{z})}{0}{-B}{(-P_{2},-P_{2},P_{1})}{(M_{2},M_{2},-M_{1})}
  \MOOJointRow{\{E\mathbin{\Vert} \sigma_{db}\}}{(-n_{x},-n_{x},-n_{z})}{0}{-B}{(P_{2},P_{2},P_{1})}{(-M_{2},-M_{2},-M_{1})}
}
\MOOJointClass{16}{g}{\(G_{g}=\bigl\{\)\(\{E\mathbin{\Vert} E\}\)\(\bigr\}\)}{
  \MOOJointRow{\{E\mathbin{\Vert} E\}}{(n_{x},n_{y},n_{z})}{A}{B}{(P_{3},P_{2},P_{1})}{(M_{3},M_{2},M_{1})}
  \MOOJointRow{\{E\mathbin{\Vert} C_{2z}\}}{(-n_{x},-n_{y},n_{z})}{A}{B}{(-P_{3},-P_{2},P_{1})}{(-M_{3},-M_{2},M_{1})}
  \MOOJointRow{\{E\mathbin{\Vert} S_{4z}^{-}\}}{(-n_{y},n_{x},n_{z})}{-A}{-B}{(P_{2},-P_{3},-P_{1})}{(-M_{2},M_{3},M_{1})}
  \MOOJointRow{\{E\mathbin{\Vert} S_{4z}^{+}\}}{(n_{y},-n_{x},n_{z})}{-A}{-B}{(-P_{2},P_{3},-P_{1})}{(M_{2},-M_{3},M_{1})}
  \MOOJointRow{\{E\mathbin{\Vert} C_{2y}\}}{(-n_{x},n_{y},-n_{z})}{A}{B}{(-P_{3},P_{2},-P_{1})}{(-M_{3},M_{2},-M_{1})}
  \MOOJointRow{\{E\mathbin{\Vert} C_{2x}\}}{(n_{x},-n_{y},-n_{z})}{A}{B}{(P_{3},-P_{2},-P_{1})}{(M_{3},-M_{2},-M_{1})}
  \MOOJointRow{\{E\mathbin{\Vert} \sigma_{da}\}}{(n_{y},n_{x},-n_{z})}{-A}{-B}{(-P_{2},-P_{3},P_{1})}{(M_{2},M_{3},-M_{1})}
  \MOOJointRow{\{E\mathbin{\Vert} \sigma_{db}\}}{(-n_{y},-n_{x},-n_{z})}{-A}{-B}{(P_{2},P_{3},P_{1})}{(-M_{2},-M_{3},-M_{1})}
  \MOOJointRow{\{C_{2\perp}\Theta\mathbin{\Vert} E\}}{(-n_{x},-n_{y},-n_{z})}{A}{-B}{(P_{3},P_{2},P_{1})}{(-M_{3},-M_{2},-M_{1})}
  \MOOJointRow{\{C_{2\perp}\Theta\mathbin{\Vert} C_{2z}\}}{(n_{x},n_{y},-n_{z})}{A}{-B}{(-P_{3},-P_{2},P_{1})}{(M_{3},M_{2},-M_{1})}
  \MOOJointRow{\{C_{2\perp}\Theta\mathbin{\Vert} S_{4z}^{-}\}}{(n_{y},-n_{x},-n_{z})}{-A}{B}{(P_{2},-P_{3},-P_{1})}{(M_{2},-M_{3},-M_{1})}
  \MOOJointRow{\{C_{2\perp}\Theta\mathbin{\Vert} S_{4z}^{+}\}}{(-n_{y},n_{x},-n_{z})}{-A}{B}{(-P_{2},P_{3},-P_{1})}{(-M_{2},M_{3},-M_{1})}
  \MOOJointRow{\{C_{2\perp}\Theta\mathbin{\Vert} C_{2y}\}}{(n_{x},-n_{y},n_{z})}{A}{-B}{(-P_{3},P_{2},-P_{1})}{(M_{3},-M_{2},M_{1})}
  \MOOJointRow{\{C_{2\perp}\Theta\mathbin{\Vert} C_{2x}\}}{(-n_{x},n_{y},n_{z})}{A}{-B}{(P_{3},-P_{2},-P_{1})}{(-M_{3},M_{2},M_{1})}
  \MOOJointRow{\{C_{2\perp}\Theta\mathbin{\Vert} \sigma_{da}\}}{(-n_{y},-n_{x},n_{z})}{-A}{B}{(-P_{2},-P_{3},P_{1})}{(-M_{2},-M_{3},M_{1})}
  \MOOJointRow{\{C_{2\perp}\Theta\mathbin{\Vert} \sigma_{db}\}}{(n_{y},n_{x},n_{z})}{-A}{B}{(P_{2},P_{3},P_{1})}{(M_{2},M_{3},M_{1})}
}
\MOOJointEndTable

\MOOJointTable{Wyckoff MOOs and tensorial forms for \mbox{\texttt{111.1.2.1.L}}, \mbox{\texttt{112.1.2.1.L}}, \mbox{\texttt{113.1.2.1.L}}, \mbox{\texttt{114.1.2.1.L}}, \mbox{\texttt{121.1.2.1.L}}, \mbox{\texttt{122.1.2.1.L}}}{tab:magnetic-orientation-063,tab:moo-responses-063}
\MOOJointClass{2}{a}{\(G_{a}=\bigl\{\)\(\{E\mathbin{\Vert} E\}\),\allowbreak{} \(\{E\mathbin{\Vert} C_{2z}\}\),\allowbreak{} \(\{E\mathbin{\Vert} S_{4z}^{-}\}\),\allowbreak{} \(\{E\mathbin{\Vert} S_{4z}^{+}\}\),\allowbreak{} \(\{C_{2\perp}\mathbin{\Vert} C_{2y}\}\),\allowbreak{} \(\{C_{2\perp}\mathbin{\Vert} C_{2x}\}\),\allowbreak{} \(\{C_{2\perp}\mathbin{\Vert} \sigma_{da}\}\),\allowbreak{} \(\{C_{2\perp}\mathbin{\Vert} \sigma_{db}\}\)\(\bigr\}\)}{
  \MOOJointRow{\{E\mathbin{\Vert} E\}}{(0,0,1)}{0}{0}{(0,0,0)}{(0,0,0)}
  \MOOJointRow{\{\Theta\mathbin{\Vert} C_{2y}\}}{(0,0,-1)}{0}{0}{(0,0,0)}{(0,0,0)}
}
\MOOJointClass{4}{b}{\(G_{b}=\bigl\{\)\(\{E\mathbin{\Vert} E\}\),\allowbreak{} \(\{\Theta\mathbin{\Vert} C_{2y}\}\),\allowbreak{} \(\{C_{2\perp}\Theta\mathbin{\Vert} C_{2z}\}\),\allowbreak{} \(\{C_{2\perp}\mathbin{\Vert} C_{2x}\}\)\(\bigr\}\)}{
  \MOOJointRow{\{E\mathbin{\Vert} E\}}{(0,1,0)}{A}{0}{(0,0,0)}{(M_{1},0,0)}
  \MOOJointRow{\{E\mathbin{\Vert} C_{2z}\}}{(0,-1,0)}{A}{0}{(0,0,0)}{(-M_{1},0,0)}
  \MOOJointRow{\{E\mathbin{\Vert} S_{4z}^{-}\}}{(-1,0,0)}{-A}{0}{(0,0,0)}{(0,M_{1},0)}
  \MOOJointRow{\{E\mathbin{\Vert} S_{4z}^{+}\}}{(1,0,0)}{-A}{0}{(0,0,0)}{(0,-M_{1},0)}
}
\MOOJointClass{4}{c}{\(G_{c}=\bigl\{\)\(\{E\mathbin{\Vert} E\}\),\allowbreak{} \(\{\Theta\mathbin{\Vert} \sigma_{db}\}\),\allowbreak{} \(\{C_{2\perp}\Theta\mathbin{\Vert} C_{2z}\}\),\allowbreak{} \(\{C_{2\perp}\mathbin{\Vert} \sigma_{da}\}\)\(\bigr\}\)}{
  \MOOJointRow{\{E\mathbin{\Vert} E\}}{(1,-1,0)}{0}{0}{(0,0,P_{1})}{(M_{1},M_{1},0)}
  \MOOJointRow{\{E\mathbin{\Vert} C_{2z}\}}{(-1,1,0)}{0}{0}{(0,0,P_{1})}{(-M_{1},-M_{1},0)}
  \MOOJointRow{\{E\mathbin{\Vert} S_{4z}^{-}\}}{(1,1,0)}{0}{0}{(0,0,-P_{1})}{(-M_{1},M_{1},0)}
  \MOOJointRow{\{E\mathbin{\Vert} S_{4z}^{+}\}}{(-1,-1,0)}{0}{0}{(0,0,-P_{1})}{(M_{1},-M_{1},0)}
}
\MOOJointClass{8}{d}{\(G_{d}=\bigl\{\)\(\{E\mathbin{\Vert} E\}\),\allowbreak{} \(\{C_{2\perp}\Theta\mathbin{\Vert} C_{2z}\}\)\(\bigr\}\)}{
  \MOOJointRow{\{E\mathbin{\Vert} E\}}{(n_{x},n_{y},0)}{A}{0}{(0,0,P_{1})}{(M_{2},M_{1},0)}
  \MOOJointRow{\{E\mathbin{\Vert} C_{2z}\}}{(-n_{x},-n_{y},0)}{A}{0}{(0,0,P_{1})}{(-M_{2},-M_{1},0)}
  \MOOJointRow{\{E\mathbin{\Vert} S_{4z}^{-}\}}{(-n_{y},n_{x},0)}{-A}{0}{(0,0,-P_{1})}{(-M_{1},M_{2},0)}
  \MOOJointRow{\{E\mathbin{\Vert} S_{4z}^{+}\}}{(n_{y},-n_{x},0)}{-A}{0}{(0,0,-P_{1})}{(M_{1},-M_{2},0)}
  \MOOJointRow{\{\Theta\mathbin{\Vert} C_{2y}\}}{(-n_{x},n_{y},0)}{A}{0}{(0,0,-P_{1})}{(M_{2},-M_{1},0)}
  \MOOJointRow{\{\Theta\mathbin{\Vert} C_{2x}\}}{(n_{x},-n_{y},0)}{A}{0}{(0,0,-P_{1})}{(-M_{2},M_{1},0)}
  \MOOJointRow{\{\Theta\mathbin{\Vert} \sigma_{da}\}}{(n_{y},n_{x},0)}{-A}{0}{(0,0,P_{1})}{(-M_{1},-M_{2},0)}
  \MOOJointRow{\{\Theta\mathbin{\Vert} \sigma_{db}\}}{(-n_{y},-n_{x},0)}{-A}{0}{(0,0,P_{1})}{(M_{1},M_{2},0)}
}
\MOOJointClass{8}{e}{\(G_{e}=\bigl\{\)\(\{E\mathbin{\Vert} E\}\),\allowbreak{} \(\{C_{2\perp}\mathbin{\Vert} C_{2y}\}\)\(\bigr\}\)}{
  \MOOJointRow{\{E\mathbin{\Vert} E\}}{(n_{x},0,n_{z})}{A}{B}{(0,P_{1},0)}{(0,M_{1},0)}
  \MOOJointRow{\{E\mathbin{\Vert} C_{2z}\}}{(-n_{x},0,n_{z})}{A}{B}{(0,-P_{1},0)}{(0,-M_{1},0)}
  \MOOJointRow{\{E\mathbin{\Vert} S_{4z}^{-}\}}{(0,n_{x},n_{z})}{-A}{-B}{(P_{1},0,0)}{(-M_{1},0,0)}
  \MOOJointRow{\{E\mathbin{\Vert} S_{4z}^{+}\}}{(0,-n_{x},n_{z})}{-A}{-B}{(-P_{1},0,0)}{(M_{1},0,0)}
  \MOOJointRow{\{\Theta\mathbin{\Vert} C_{2y}\}}{(-n_{x},0,-n_{z})}{A}{-B}{(0,P_{1},0)}{(0,-M_{1},0)}
  \MOOJointRow{\{\Theta\mathbin{\Vert} C_{2x}\}}{(n_{x},0,-n_{z})}{A}{-B}{(0,-P_{1},0)}{(0,M_{1},0)}
  \MOOJointRow{\{\Theta\mathbin{\Vert} \sigma_{da}\}}{(0,n_{x},-n_{z})}{-A}{B}{(-P_{1},0,0)}{(-M_{1},0,0)}
  \MOOJointRow{\{\Theta\mathbin{\Vert} \sigma_{db}\}}{(0,-n_{x},-n_{z})}{-A}{B}{(P_{1},0,0)}{(M_{1},0,0)}
}
\MOOJointClass{8}{f}{\(G_{f}=\bigl\{\)\(\{E\mathbin{\Vert} E\}\),\allowbreak{} \(\{C_{2\perp}\mathbin{\Vert} \sigma_{db}\}\)\(\bigr\}\)}{
  \MOOJointRow{\{E\mathbin{\Vert} E\}}{(n_{x},n_{x},n_{z})}{0}{0}{(P_{2},P_{2},P_{1})}{(-M_{1},M_{1},0)}
  \MOOJointRow{\{E\mathbin{\Vert} C_{2z}\}}{(-n_{x},-n_{x},n_{z})}{0}{0}{(-P_{2},-P_{2},P_{1})}{(M_{1},-M_{1},0)}
  \MOOJointRow{\{E\mathbin{\Vert} S_{4z}^{-}\}}{(-n_{x},n_{x},n_{z})}{0}{0}{(P_{2},-P_{2},-P_{1})}{(-M_{1},-M_{1},0)}
  \MOOJointRow{\{E\mathbin{\Vert} S_{4z}^{+}\}}{(n_{x},-n_{x},n_{z})}{0}{0}{(-P_{2},P_{2},-P_{1})}{(M_{1},M_{1},0)}
  \MOOJointRow{\{\Theta\mathbin{\Vert} C_{2y}\}}{(-n_{x},n_{x},-n_{z})}{0}{0}{(-P_{2},P_{2},-P_{1})}{(-M_{1},-M_{1},0)}
  \MOOJointRow{\{\Theta\mathbin{\Vert} C_{2x}\}}{(n_{x},-n_{x},-n_{z})}{0}{0}{(P_{2},-P_{2},-P_{1})}{(M_{1},M_{1},0)}
  \MOOJointRow{\{\Theta\mathbin{\Vert} \sigma_{da}\}}{(n_{x},n_{x},-n_{z})}{0}{0}{(-P_{2},-P_{2},P_{1})}{(-M_{1},M_{1},0)}
  \MOOJointRow{\{\Theta\mathbin{\Vert} \sigma_{db}\}}{(-n_{x},-n_{x},-n_{z})}{0}{0}{(P_{2},P_{2},P_{1})}{(M_{1},-M_{1},0)}
}
\MOOJointClass{16}{g}{\(G_{g}=\bigl\{\)\(\{E\mathbin{\Vert} E\}\)\(\bigr\}\)}{
  \MOOJointRow{\{E\mathbin{\Vert} E\}}{(n_{x},n_{y},n_{z})}{A}{B}{(P_{3},P_{2},P_{1})}{(M_{3},M_{2},M_{1})}
  \MOOJointRow{\{E\mathbin{\Vert} C_{2z}\}}{(-n_{x},-n_{y},n_{z})}{A}{B}{(-P_{3},-P_{2},P_{1})}{(-M_{3},-M_{2},M_{1})}
  \MOOJointRow{\{E\mathbin{\Vert} S_{4z}^{-}\}}{(-n_{y},n_{x},n_{z})}{-A}{-B}{(P_{2},-P_{3},-P_{1})}{(-M_{2},M_{3},M_{1})}
  \MOOJointRow{\{E\mathbin{\Vert} S_{4z}^{+}\}}{(n_{y},-n_{x},n_{z})}{-A}{-B}{(-P_{2},P_{3},-P_{1})}{(M_{2},-M_{3},M_{1})}
  \MOOJointRow{\{\Theta\mathbin{\Vert} C_{2y}\}}{(-n_{x},n_{y},-n_{z})}{A}{-B}{(-P_{3},P_{2},-P_{1})}{(M_{3},-M_{2},M_{1})}
  \MOOJointRow{\{\Theta\mathbin{\Vert} C_{2x}\}}{(n_{x},-n_{y},-n_{z})}{A}{-B}{(P_{3},-P_{2},-P_{1})}{(-M_{3},M_{2},M_{1})}
  \MOOJointRow{\{\Theta\mathbin{\Vert} \sigma_{da}\}}{(n_{y},n_{x},-n_{z})}{-A}{B}{(-P_{2},-P_{3},P_{1})}{(-M_{2},-M_{3},M_{1})}
  \MOOJointRow{\{\Theta\mathbin{\Vert} \sigma_{db}\}}{(-n_{y},-n_{x},-n_{z})}{-A}{B}{(P_{2},P_{3},P_{1})}{(M_{2},M_{3},M_{1})}
  \MOOJointRow{\{C_{2\perp}\Theta\mathbin{\Vert} E\}}{(-n_{x},-n_{y},-n_{z})}{A}{-B}{(P_{3},P_{2},P_{1})}{(-M_{3},-M_{2},-M_{1})}
  \MOOJointRow{\{C_{2\perp}\Theta\mathbin{\Vert} C_{2z}\}}{(n_{x},n_{y},-n_{z})}{A}{-B}{(-P_{3},-P_{2},P_{1})}{(M_{3},M_{2},-M_{1})}
  \MOOJointRow{\{C_{2\perp}\Theta\mathbin{\Vert} S_{4z}^{-}\}}{(n_{y},-n_{x},-n_{z})}{-A}{B}{(P_{2},-P_{3},-P_{1})}{(M_{2},-M_{3},-M_{1})}
  \MOOJointRow{\{C_{2\perp}\Theta\mathbin{\Vert} S_{4z}^{+}\}}{(-n_{y},n_{x},-n_{z})}{-A}{B}{(-P_{2},P_{3},-P_{1})}{(-M_{2},M_{3},-M_{1})}
  \MOOJointRow{\{C_{2\perp}\mathbin{\Vert} C_{2y}\}}{(n_{x},-n_{y},n_{z})}{A}{B}{(-P_{3},P_{2},-P_{1})}{(-M_{3},M_{2},-M_{1})}
  \MOOJointRow{\{C_{2\perp}\mathbin{\Vert} C_{2x}\}}{(-n_{x},n_{y},n_{z})}{A}{B}{(P_{3},-P_{2},-P_{1})}{(M_{3},-M_{2},-M_{1})}
  \MOOJointRow{\{C_{2\perp}\mathbin{\Vert} \sigma_{da}\}}{(-n_{y},-n_{x},n_{z})}{-A}{-B}{(-P_{2},-P_{3},P_{1})}{(M_{2},M_{3},-M_{1})}
  \MOOJointRow{\{C_{2\perp}\mathbin{\Vert} \sigma_{db}\}}{(n_{y},n_{x},n_{z})}{-A}{-B}{(P_{2},P_{3},P_{1})}{(-M_{2},-M_{3},-M_{1})}
}
\MOOJointEndTable

\MOOJointTable{Wyckoff MOOs and tensorial forms for \mbox{\texttt{111.1.2.2.L}}, \mbox{\texttt{112.1.2.2.L}}, \mbox{\texttt{113.1.2.2.L}}, \mbox{\texttt{114.1.2.2.L}}, \mbox{\texttt{121.1.2.2.L}}, \mbox{\texttt{122.1.2.2.L}}}{tab:magnetic-orientation-064,tab:moo-responses-064}
\MOOJointClass{2}{a}{\(G_{a}=\bigl\{\)\(\{E\mathbin{\Vert} E\}\),\allowbreak{} \(\{E\mathbin{\Vert} C_{2z}\}\),\allowbreak{} \(\{\Theta\mathbin{\Vert} S_{4z}^{-}\}\),\allowbreak{} \(\{\Theta\mathbin{\Vert} S_{4z}^{+}\}\),\allowbreak{} \(\{C_{2\perp}\Theta\mathbin{\Vert} \sigma_{da}\}\),\allowbreak{} \(\{C_{2\perp}\Theta\mathbin{\Vert} \sigma_{db}\}\),\allowbreak{} \(\{C_{2\perp}\mathbin{\Vert} C_{2y}\}\),\allowbreak{} \(\{C_{2\perp}\mathbin{\Vert} C_{2x}\}\)\(\bigr\}\)}{
  \MOOJointRow{\{E\mathbin{\Vert} E\}}{(0,0,1)}{0}{B}{(0,0,0)}{(0,0,0)}
  \MOOJointRow{\{E\mathbin{\Vert} \sigma_{da}\}}{(0,0,-1)}{0}{-B}{(0,0,0)}{(0,0,0)}
}
\MOOJointClass{4}{b}{\(G_{b}=\bigl\{\)\(\{E\mathbin{\Vert} E\}\),\allowbreak{} \(\{\Theta\mathbin{\Vert} C_{2y}\}\),\allowbreak{} \(\{C_{2\perp}\Theta\mathbin{\Vert} C_{2z}\}\),\allowbreak{} \(\{C_{2\perp}\mathbin{\Vert} C_{2x}\}\)\(\bigr\}\)}{
  \MOOJointRow{\{E\mathbin{\Vert} E\}}{(0,1,0)}{A}{0}{(0,0,0)}{(M_{1},0,0)}
  \MOOJointRow{\{E\mathbin{\Vert} C_{2z}\}}{(0,-1,0)}{A}{0}{(0,0,0)}{(-M_{1},0,0)}
  \MOOJointRow{\{E\mathbin{\Vert} \sigma_{da}\}}{(1,0,0)}{-A}{0}{(0,0,0)}{(0,M_{1},0)}
  \MOOJointRow{\{E\mathbin{\Vert} \sigma_{db}\}}{(-1,0,0)}{-A}{0}{(0,0,0)}{(0,-M_{1},0)}
}
\MOOJointClass{4}{c}{\(G_{c}=\bigl\{\)\(\{E\mathbin{\Vert} E\}\),\allowbreak{} \(\{E\mathbin{\Vert} \sigma_{db}\}\),\allowbreak{} \(\{C_{2\perp}\Theta\mathbin{\Vert} C_{2z}\}\),\allowbreak{} \(\{C_{2\perp}\Theta\mathbin{\Vert} \sigma_{da}\}\)\(\bigr\}\)}{
  \MOOJointRow{\{E\mathbin{\Vert} E\}}{(1,-1,0)}{0}{0}{(0,0,P_{1})}{(-M_{1},M_{1},0)}
  \MOOJointRow{\{E\mathbin{\Vert} C_{2z}\}}{(-1,1,0)}{0}{0}{(0,0,P_{1})}{(M_{1},-M_{1},0)}
  \MOOJointRow{\{\Theta\mathbin{\Vert} S_{4z}^{-}\}}{(1,1,0)}{0}{0}{(0,0,-P_{1})}{(M_{1},M_{1},0)}
  \MOOJointRow{\{\Theta\mathbin{\Vert} S_{4z}^{+}\}}{(-1,-1,0)}{0}{0}{(0,0,-P_{1})}{(-M_{1},-M_{1},0)}
}
\MOOJointClass{8}{d}{\(G_{d}=\bigl\{\)\(\{E\mathbin{\Vert} E\}\),\allowbreak{} \(\{C_{2\perp}\Theta\mathbin{\Vert} C_{2z}\}\)\(\bigr\}\)}{
  \MOOJointRow{\{E\mathbin{\Vert} E\}}{(n_{x},n_{y},0)}{A}{0}{(0,0,P_{1})}{(M_{2},M_{1},0)}
  \MOOJointRow{\{E\mathbin{\Vert} C_{2z}\}}{(-n_{x},-n_{y},0)}{A}{0}{(0,0,P_{1})}{(-M_{2},-M_{1},0)}
  \MOOJointRow{\{E\mathbin{\Vert} \sigma_{da}\}}{(n_{y},n_{x},0)}{-A}{0}{(0,0,P_{1})}{(M_{1},M_{2},0)}
  \MOOJointRow{\{E\mathbin{\Vert} \sigma_{db}\}}{(-n_{y},-n_{x},0)}{-A}{0}{(0,0,P_{1})}{(-M_{1},-M_{2},0)}
  \MOOJointRow{\{\Theta\mathbin{\Vert} S_{4z}^{-}\}}{(-n_{y},n_{x},0)}{-A}{0}{(0,0,-P_{1})}{(M_{1},-M_{2},0)}
  \MOOJointRow{\{\Theta\mathbin{\Vert} S_{4z}^{+}\}}{(n_{y},-n_{x},0)}{-A}{0}{(0,0,-P_{1})}{(-M_{1},M_{2},0)}
  \MOOJointRow{\{\Theta\mathbin{\Vert} C_{2y}\}}{(-n_{x},n_{y},0)}{A}{0}{(0,0,-P_{1})}{(M_{2},-M_{1},0)}
  \MOOJointRow{\{\Theta\mathbin{\Vert} C_{2x}\}}{(n_{x},-n_{y},0)}{A}{0}{(0,0,-P_{1})}{(-M_{2},M_{1},0)}
}
\MOOJointClass{8}{e}{\(G_{e}=\bigl\{\)\(\{E\mathbin{\Vert} E\}\),\allowbreak{} \(\{C_{2\perp}\mathbin{\Vert} C_{2y}\}\)\(\bigr\}\)}{
  \MOOJointRow{\{E\mathbin{\Vert} E\}}{(n_{x},0,n_{z})}{A}{B}{(0,P_{1},0)}{(0,M_{1},0)}
  \MOOJointRow{\{E\mathbin{\Vert} C_{2z}\}}{(-n_{x},0,n_{z})}{A}{B}{(0,-P_{1},0)}{(0,-M_{1},0)}
  \MOOJointRow{\{E\mathbin{\Vert} \sigma_{da}\}}{(0,n_{x},-n_{z})}{-A}{-B}{(-P_{1},0,0)}{(M_{1},0,0)}
  \MOOJointRow{\{E\mathbin{\Vert} \sigma_{db}\}}{(0,-n_{x},-n_{z})}{-A}{-B}{(P_{1},0,0)}{(-M_{1},0,0)}
  \MOOJointRow{\{\Theta\mathbin{\Vert} S_{4z}^{-}\}}{(0,n_{x},n_{z})}{-A}{B}{(P_{1},0,0)}{(M_{1},0,0)}
  \MOOJointRow{\{\Theta\mathbin{\Vert} S_{4z}^{+}\}}{(0,-n_{x},n_{z})}{-A}{B}{(-P_{1},0,0)}{(-M_{1},0,0)}
  \MOOJointRow{\{\Theta\mathbin{\Vert} C_{2y}\}}{(-n_{x},0,-n_{z})}{A}{-B}{(0,P_{1},0)}{(0,-M_{1},0)}
  \MOOJointRow{\{\Theta\mathbin{\Vert} C_{2x}\}}{(n_{x},0,-n_{z})}{A}{-B}{(0,-P_{1},0)}{(0,M_{1},0)}
}
\MOOJointClass{8}{f}{\(G_{f}=\bigl\{\)\(\{E\mathbin{\Vert} E\}\),\allowbreak{} \(\{C_{2\perp}\Theta\mathbin{\Vert} \sigma_{db}\}\)\(\bigr\}\)}{
  \MOOJointRow{\{E\mathbin{\Vert} E\}}{(n_{x},n_{x},n_{z})}{0}{B}{(P_{2},P_{2},P_{1})}{(M_{2},M_{2},M_{1})}
  \MOOJointRow{\{E\mathbin{\Vert} C_{2z}\}}{(-n_{x},-n_{x},n_{z})}{0}{B}{(-P_{2},-P_{2},P_{1})}{(-M_{2},-M_{2},M_{1})}
  \MOOJointRow{\{E\mathbin{\Vert} \sigma_{da}\}}{(n_{x},n_{x},-n_{z})}{0}{-B}{(-P_{2},-P_{2},P_{1})}{(M_{2},M_{2},-M_{1})}
  \MOOJointRow{\{E\mathbin{\Vert} \sigma_{db}\}}{(-n_{x},-n_{x},-n_{z})}{0}{-B}{(P_{2},P_{2},P_{1})}{(-M_{2},-M_{2},-M_{1})}
  \MOOJointRow{\{\Theta\mathbin{\Vert} S_{4z}^{-}\}}{(-n_{x},n_{x},n_{z})}{0}{B}{(P_{2},-P_{2},-P_{1})}{(M_{2},-M_{2},-M_{1})}
  \MOOJointRow{\{\Theta\mathbin{\Vert} S_{4z}^{+}\}}{(n_{x},-n_{x},n_{z})}{0}{B}{(-P_{2},P_{2},-P_{1})}{(-M_{2},M_{2},-M_{1})}
  \MOOJointRow{\{\Theta\mathbin{\Vert} C_{2y}\}}{(-n_{x},n_{x},-n_{z})}{0}{-B}{(-P_{2},P_{2},-P_{1})}{(M_{2},-M_{2},M_{1})}
  \MOOJointRow{\{\Theta\mathbin{\Vert} C_{2x}\}}{(n_{x},-n_{x},-n_{z})}{0}{-B}{(P_{2},-P_{2},-P_{1})}{(-M_{2},M_{2},M_{1})}
}
\MOOJointClass{16}{g}{\(G_{g}=\bigl\{\)\(\{E\mathbin{\Vert} E\}\)\(\bigr\}\)}{
  \MOOJointRow{\{E\mathbin{\Vert} E\}}{(n_{x},n_{y},n_{z})}{A}{B}{(P_{3},P_{2},P_{1})}{(M_{3},M_{2},M_{1})}
  \MOOJointRow{\{E\mathbin{\Vert} C_{2z}\}}{(-n_{x},-n_{y},n_{z})}{A}{B}{(-P_{3},-P_{2},P_{1})}{(-M_{3},-M_{2},M_{1})}
  \MOOJointRow{\{E\mathbin{\Vert} \sigma_{da}\}}{(n_{y},n_{x},-n_{z})}{-A}{-B}{(-P_{2},-P_{3},P_{1})}{(M_{2},M_{3},-M_{1})}
  \MOOJointRow{\{E\mathbin{\Vert} \sigma_{db}\}}{(-n_{y},-n_{x},-n_{z})}{-A}{-B}{(P_{2},P_{3},P_{1})}{(-M_{2},-M_{3},-M_{1})}
  \MOOJointRow{\{\Theta\mathbin{\Vert} S_{4z}^{-}\}}{(-n_{y},n_{x},n_{z})}{-A}{B}{(P_{2},-P_{3},-P_{1})}{(M_{2},-M_{3},-M_{1})}
  \MOOJointRow{\{\Theta\mathbin{\Vert} S_{4z}^{+}\}}{(n_{y},-n_{x},n_{z})}{-A}{B}{(-P_{2},P_{3},-P_{1})}{(-M_{2},M_{3},-M_{1})}
  \MOOJointRow{\{\Theta\mathbin{\Vert} C_{2y}\}}{(-n_{x},n_{y},-n_{z})}{A}{-B}{(-P_{3},P_{2},-P_{1})}{(M_{3},-M_{2},M_{1})}
  \MOOJointRow{\{\Theta\mathbin{\Vert} C_{2x}\}}{(n_{x},-n_{y},-n_{z})}{A}{-B}{(P_{3},-P_{2},-P_{1})}{(-M_{3},M_{2},M_{1})}
  \MOOJointRow{\{C_{2\perp}\Theta\mathbin{\Vert} E\}}{(-n_{x},-n_{y},-n_{z})}{A}{-B}{(P_{3},P_{2},P_{1})}{(-M_{3},-M_{2},-M_{1})}
  \MOOJointRow{\{C_{2\perp}\Theta\mathbin{\Vert} C_{2z}\}}{(n_{x},n_{y},-n_{z})}{A}{-B}{(-P_{3},-P_{2},P_{1})}{(M_{3},M_{2},-M_{1})}
  \MOOJointRow{\{C_{2\perp}\Theta\mathbin{\Vert} \sigma_{da}\}}{(-n_{y},-n_{x},n_{z})}{-A}{B}{(-P_{2},-P_{3},P_{1})}{(-M_{2},-M_{3},M_{1})}
  \MOOJointRow{\{C_{2\perp}\Theta\mathbin{\Vert} \sigma_{db}\}}{(n_{y},n_{x},n_{z})}{-A}{B}{(P_{2},P_{3},P_{1})}{(M_{2},M_{3},M_{1})}
  \MOOJointRow{\{C_{2\perp}\mathbin{\Vert} S_{4z}^{-}\}}{(n_{y},-n_{x},-n_{z})}{-A}{-B}{(P_{2},-P_{3},-P_{1})}{(-M_{2},M_{3},M_{1})}
  \MOOJointRow{\{C_{2\perp}\mathbin{\Vert} S_{4z}^{+}\}}{(-n_{y},n_{x},-n_{z})}{-A}{-B}{(-P_{2},P_{3},-P_{1})}{(M_{2},-M_{3},M_{1})}
  \MOOJointRow{\{C_{2\perp}\mathbin{\Vert} C_{2y}\}}{(n_{x},-n_{y},n_{z})}{A}{B}{(-P_{3},P_{2},-P_{1})}{(-M_{3},M_{2},-M_{1})}
  \MOOJointRow{\{C_{2\perp}\mathbin{\Vert} C_{2x}\}}{(-n_{x},n_{y},n_{z})}{A}{B}{(P_{3},-P_{2},-P_{1})}{(M_{3},-M_{2},-M_{1})}
}
\MOOJointEndTable

\MOOJointTable{Wyckoff MOOs and tensorial forms for \mbox{\texttt{111.1.2.3.L}}, \mbox{\texttt{112.1.2.3.L}}, \mbox{\texttt{113.1.2.3.L}}, \mbox{\texttt{114.1.2.3.L}}, \mbox{\texttt{121.1.2.3.L}}, \mbox{\texttt{122.1.2.3.L}}}{tab:magnetic-orientation-065,tab:moo-responses-065}
\MOOJointClass{2}{a}{\(G_{a}=\bigl\{\)\(\{E\mathbin{\Vert} E\}\),\allowbreak{} \(\{E\mathbin{\Vert} C_{2z}\}\),\allowbreak{} \(\{\Theta\mathbin{\Vert} S_{4z}^{-}\}\),\allowbreak{} \(\{\Theta\mathbin{\Vert} S_{4z}^{+}\}\),\allowbreak{} \(\{C_{2\perp}\Theta\mathbin{\Vert} C_{2y}\}\),\allowbreak{} \(\{C_{2\perp}\Theta\mathbin{\Vert} C_{2x}\}\),\allowbreak{} \(\{C_{2\perp}\mathbin{\Vert} \sigma_{db}\}\),\allowbreak{} \(\{C_{2\perp}\mathbin{\Vert} \sigma_{da}\}\)\(\bigr\}\)}{
  \MOOJointRow{\{E\mathbin{\Vert} E\}}{(0,0,1)}{0}{0}{(0,0,0)}{(0,0,0)}
  \MOOJointRow{\{E\mathbin{\Vert} C_{2y}\}}{(0,0,-1)}{0}{0}{(0,0,0)}{(0,0,0)}
}
\MOOJointClass{4}{b}{\(G_{b}=\bigl\{\)\(\{E\mathbin{\Vert} E\}\),\allowbreak{} \(\{E\mathbin{\Vert} C_{2y}\}\),\allowbreak{} \(\{C_{2\perp}\Theta\mathbin{\Vert} C_{2z}\}\),\allowbreak{} \(\{C_{2\perp}\Theta\mathbin{\Vert} C_{2x}\}\)\(\bigr\}\)}{
  \MOOJointRow{\{E\mathbin{\Vert} E\}}{(0,1,0)}{A}{0}{(0,0,0)}{(0,M_{1},0)}
  \MOOJointRow{\{E\mathbin{\Vert} C_{2z}\}}{(0,-1,0)}{A}{0}{(0,0,0)}{(0,-M_{1},0)}
  \MOOJointRow{\{\Theta\mathbin{\Vert} S_{4z}^{-}\}}{(-1,0,0)}{-A}{0}{(0,0,0)}{(M_{1},0,0)}
  \MOOJointRow{\{\Theta\mathbin{\Vert} S_{4z}^{+}\}}{(1,0,0)}{-A}{0}{(0,0,0)}{(-M_{1},0,0)}
}
\MOOJointClass{4}{c}{\(G_{c}=\bigl\{\)\(\{E\mathbin{\Vert} E\}\),\allowbreak{} \(\{\Theta\mathbin{\Vert} \sigma_{db}\}\),\allowbreak{} \(\{C_{2\perp}\Theta\mathbin{\Vert} C_{2z}\}\),\allowbreak{} \(\{C_{2\perp}\mathbin{\Vert} \sigma_{da}\}\)\(\bigr\}\)}{
  \MOOJointRow{\{E\mathbin{\Vert} E\}}{(1,-1,0)}{0}{0}{(0,0,P_{1})}{(M_{1},M_{1},0)}
  \MOOJointRow{\{E\mathbin{\Vert} C_{2z}\}}{(-1,1,0)}{0}{0}{(0,0,P_{1})}{(-M_{1},-M_{1},0)}
  \MOOJointRow{\{E\mathbin{\Vert} C_{2y}\}}{(-1,-1,0)}{0}{0}{(0,0,-P_{1})}{(-M_{1},M_{1},0)}
  \MOOJointRow{\{E\mathbin{\Vert} C_{2x}\}}{(1,1,0)}{0}{0}{(0,0,-P_{1})}{(M_{1},-M_{1},0)}
}
\MOOJointClass{8}{d}{\(G_{d}=\bigl\{\)\(\{E\mathbin{\Vert} E\}\),\allowbreak{} \(\{C_{2\perp}\Theta\mathbin{\Vert} C_{2z}\}\)\(\bigr\}\)}{
  \MOOJointRow{\{E\mathbin{\Vert} E\}}{(n_{x},n_{y},0)}{A}{0}{(0,0,P_{1})}{(M_{2},M_{1},0)}
  \MOOJointRow{\{E\mathbin{\Vert} C_{2z}\}}{(-n_{x},-n_{y},0)}{A}{0}{(0,0,P_{1})}{(-M_{2},-M_{1},0)}
  \MOOJointRow{\{E\mathbin{\Vert} C_{2y}\}}{(-n_{x},n_{y},0)}{A}{0}{(0,0,-P_{1})}{(-M_{2},M_{1},0)}
  \MOOJointRow{\{E\mathbin{\Vert} C_{2x}\}}{(n_{x},-n_{y},0)}{A}{0}{(0,0,-P_{1})}{(M_{2},-M_{1},0)}
  \MOOJointRow{\{\Theta\mathbin{\Vert} S_{4z}^{-}\}}{(-n_{y},n_{x},0)}{-A}{0}{(0,0,-P_{1})}{(M_{1},-M_{2},0)}
  \MOOJointRow{\{\Theta\mathbin{\Vert} S_{4z}^{+}\}}{(n_{y},-n_{x},0)}{-A}{0}{(0,0,-P_{1})}{(-M_{1},M_{2},0)}
  \MOOJointRow{\{\Theta\mathbin{\Vert} \sigma_{db}\}}{(-n_{y},-n_{x},0)}{-A}{0}{(0,0,P_{1})}{(M_{1},M_{2},0)}
  \MOOJointRow{\{\Theta\mathbin{\Vert} \sigma_{da}\}}{(n_{y},n_{x},0)}{-A}{0}{(0,0,P_{1})}{(-M_{1},-M_{2},0)}
}
\MOOJointClass{8}{e}{\(G_{e}=\bigl\{\)\(\{E\mathbin{\Vert} E\}\),\allowbreak{} \(\{C_{2\perp}\Theta\mathbin{\Vert} C_{2y}\}\)\(\bigr\}\)}{
  \MOOJointRow{\{E\mathbin{\Vert} E\}}{(n_{x},0,n_{z})}{A}{0}{(0,P_{1},0)}{(M_{2},0,M_{1})}
  \MOOJointRow{\{E\mathbin{\Vert} C_{2z}\}}{(-n_{x},0,n_{z})}{A}{0}{(0,-P_{1},0)}{(-M_{2},0,M_{1})}
  \MOOJointRow{\{E\mathbin{\Vert} C_{2y}\}}{(-n_{x},0,-n_{z})}{A}{0}{(0,P_{1},0)}{(-M_{2},0,-M_{1})}
  \MOOJointRow{\{E\mathbin{\Vert} C_{2x}\}}{(n_{x},0,-n_{z})}{A}{0}{(0,-P_{1},0)}{(M_{2},0,-M_{1})}
  \MOOJointRow{\{\Theta\mathbin{\Vert} S_{4z}^{-}\}}{(0,n_{x},n_{z})}{-A}{0}{(P_{1},0,0)}{(0,-M_{2},-M_{1})}
  \MOOJointRow{\{\Theta\mathbin{\Vert} S_{4z}^{+}\}}{(0,-n_{x},n_{z})}{-A}{0}{(-P_{1},0,0)}{(0,M_{2},-M_{1})}
  \MOOJointRow{\{\Theta\mathbin{\Vert} \sigma_{db}\}}{(0,-n_{x},-n_{z})}{-A}{0}{(P_{1},0,0)}{(0,M_{2},M_{1})}
  \MOOJointRow{\{\Theta\mathbin{\Vert} \sigma_{da}\}}{(0,n_{x},-n_{z})}{-A}{0}{(-P_{1},0,0)}{(0,-M_{2},M_{1})}
}
\MOOJointClass{8}{f}{\(G_{f}=\bigl\{\)\(\{E\mathbin{\Vert} E\}\),\allowbreak{} \(\{C_{2\perp}\mathbin{\Vert} \sigma_{db}\}\)\(\bigr\}\)}{
  \MOOJointRow{\{E\mathbin{\Vert} E\}}{(n_{x},n_{x},n_{z})}{0}{0}{(P_{2},P_{2},P_{1})}{(-M_{1},M_{1},0)}
  \MOOJointRow{\{E\mathbin{\Vert} C_{2z}\}}{(-n_{x},-n_{x},n_{z})}{0}{0}{(-P_{2},-P_{2},P_{1})}{(M_{1},-M_{1},0)}
  \MOOJointRow{\{E\mathbin{\Vert} C_{2y}\}}{(-n_{x},n_{x},-n_{z})}{0}{0}{(-P_{2},P_{2},-P_{1})}{(M_{1},M_{1},0)}
  \MOOJointRow{\{E\mathbin{\Vert} C_{2x}\}}{(n_{x},-n_{x},-n_{z})}{0}{0}{(P_{2},-P_{2},-P_{1})}{(-M_{1},-M_{1},0)}
  \MOOJointRow{\{\Theta\mathbin{\Vert} S_{4z}^{-}\}}{(-n_{x},n_{x},n_{z})}{0}{0}{(P_{2},-P_{2},-P_{1})}{(M_{1},M_{1},0)}
  \MOOJointRow{\{\Theta\mathbin{\Vert} S_{4z}^{+}\}}{(n_{x},-n_{x},n_{z})}{0}{0}{(-P_{2},P_{2},-P_{1})}{(-M_{1},-M_{1},0)}
  \MOOJointRow{\{\Theta\mathbin{\Vert} \sigma_{db}\}}{(-n_{x},-n_{x},-n_{z})}{0}{0}{(P_{2},P_{2},P_{1})}{(M_{1},-M_{1},0)}
  \MOOJointRow{\{\Theta\mathbin{\Vert} \sigma_{da}\}}{(n_{x},n_{x},-n_{z})}{0}{0}{(-P_{2},-P_{2},P_{1})}{(-M_{1},M_{1},0)}
}
\MOOJointClass{16}{g}{\(G_{g}=\bigl\{\)\(\{E\mathbin{\Vert} E\}\)\(\bigr\}\)}{
  \MOOJointRow{\{E\mathbin{\Vert} E\}}{(n_{x},n_{y},n_{z})}{A}{B}{(P_{3},P_{2},P_{1})}{(M_{3},M_{2},M_{1})}
  \MOOJointRow{\{E\mathbin{\Vert} C_{2z}\}}{(-n_{x},-n_{y},n_{z})}{A}{B}{(-P_{3},-P_{2},P_{1})}{(-M_{3},-M_{2},M_{1})}
  \MOOJointRow{\{E\mathbin{\Vert} C_{2y}\}}{(-n_{x},n_{y},-n_{z})}{A}{B}{(-P_{3},P_{2},-P_{1})}{(-M_{3},M_{2},-M_{1})}
  \MOOJointRow{\{E\mathbin{\Vert} C_{2x}\}}{(n_{x},-n_{y},-n_{z})}{A}{B}{(P_{3},-P_{2},-P_{1})}{(M_{3},-M_{2},-M_{1})}
  \MOOJointRow{\{\Theta\mathbin{\Vert} S_{4z}^{-}\}}{(-n_{y},n_{x},n_{z})}{-A}{B}{(P_{2},-P_{3},-P_{1})}{(M_{2},-M_{3},-M_{1})}
  \MOOJointRow{\{\Theta\mathbin{\Vert} S_{4z}^{+}\}}{(n_{y},-n_{x},n_{z})}{-A}{B}{(-P_{2},P_{3},-P_{1})}{(-M_{2},M_{3},-M_{1})}
  \MOOJointRow{\{\Theta\mathbin{\Vert} \sigma_{db}\}}{(-n_{y},-n_{x},-n_{z})}{-A}{B}{(P_{2},P_{3},P_{1})}{(M_{2},M_{3},M_{1})}
  \MOOJointRow{\{\Theta\mathbin{\Vert} \sigma_{da}\}}{(n_{y},n_{x},-n_{z})}{-A}{B}{(-P_{2},-P_{3},P_{1})}{(-M_{2},-M_{3},M_{1})}
  \MOOJointRow{\{C_{2\perp}\Theta\mathbin{\Vert} E\}}{(-n_{x},-n_{y},-n_{z})}{A}{-B}{(P_{3},P_{2},P_{1})}{(-M_{3},-M_{2},-M_{1})}
  \MOOJointRow{\{C_{2\perp}\Theta\mathbin{\Vert} C_{2z}\}}{(n_{x},n_{y},-n_{z})}{A}{-B}{(-P_{3},-P_{2},P_{1})}{(M_{3},M_{2},-M_{1})}
  \MOOJointRow{\{C_{2\perp}\Theta\mathbin{\Vert} C_{2y}\}}{(n_{x},-n_{y},n_{z})}{A}{-B}{(-P_{3},P_{2},-P_{1})}{(M_{3},-M_{2},M_{1})}
  \MOOJointRow{\{C_{2\perp}\Theta\mathbin{\Vert} C_{2x}\}}{(-n_{x},n_{y},n_{z})}{A}{-B}{(P_{3},-P_{2},-P_{1})}{(-M_{3},M_{2},M_{1})}
  \MOOJointRow{\{C_{2\perp}\mathbin{\Vert} S_{4z}^{-}\}}{(n_{y},-n_{x},-n_{z})}{-A}{-B}{(P_{2},-P_{3},-P_{1})}{(-M_{2},M_{3},M_{1})}
  \MOOJointRow{\{C_{2\perp}\mathbin{\Vert} S_{4z}^{+}\}}{(-n_{y},n_{x},-n_{z})}{-A}{-B}{(-P_{2},P_{3},-P_{1})}{(M_{2},-M_{3},M_{1})}
  \MOOJointRow{\{C_{2\perp}\mathbin{\Vert} \sigma_{db}\}}{(n_{y},n_{x},n_{z})}{-A}{-B}{(P_{2},P_{3},P_{1})}{(-M_{2},-M_{3},-M_{1})}
  \MOOJointRow{\{C_{2\perp}\mathbin{\Vert} \sigma_{da}\}}{(-n_{y},-n_{x},n_{z})}{-A}{-B}{(-P_{2},-P_{3},P_{1})}{(M_{2},M_{3},-M_{1})}
}
\MOOJointEndTable

\MOOJointTable{Wyckoff MOOs and tensorial forms for \mbox{\texttt{111.2.1.1.L}}, \mbox{\texttt{111.2.1.2.L}}, \mbox{\texttt{111.2.1.3.L}}, \mbox{\texttt{111.2.1.4.L}}, \mbox{\texttt{111.2.1.5.L}}, \mbox{\texttt{111.2.1.6.L}}, \mbox{\texttt{112.2.1.1.L}}, \mbox{\texttt{112.2.1.2.L}}, \mbox{\texttt{113.2.1.1.L}}, \mbox{\texttt{113.2.1.2.L}}, \mbox{\texttt{121.2.1.1.L}}, \mbox{\texttt{121.2.1.2.L}}, \mbox{\texttt{121.2.1.3.L}}, \mbox{\texttt{121.2.1.4.L}}}{tab:magnetic-orientation-066,tab:moo-responses-066}
\MOOJointClass{2}{a}{\(G_{a}=\bigl\{\)\(\{E\mathbin{\Vert} E\}\),\allowbreak{} \(\{E\mathbin{\Vert} C_{2z}\}\),\allowbreak{} \(\{E\mathbin{\Vert} S_{4z}^{-}\}\),\allowbreak{} \(\{E\mathbin{\Vert} S_{4z}^{+}\}\),\allowbreak{} \(\{\Theta\mathbin{\Vert} E\}\),\allowbreak{} \(\{\Theta\mathbin{\Vert} C_{2z}\}\),\allowbreak{} \(\{\Theta\mathbin{\Vert} S_{4z}^{-}\}\),\allowbreak{} \(\{\Theta\mathbin{\Vert} S_{4z}^{+}\}\),\allowbreak{} \(\{C_{2\perp}\Theta\mathbin{\Vert} C_{2y}\}\),\allowbreak{} \(\{C_{2\perp}\Theta\mathbin{\Vert} C_{2x}\}\),\allowbreak{} \(\{C_{2\perp}\Theta\mathbin{\Vert} \sigma_{da}\}\),\allowbreak{} \(\{C_{2\perp}\Theta\mathbin{\Vert} \sigma_{db}\}\),\allowbreak{} \(\{C_{2\perp}\mathbin{\Vert} C_{2y}\}\),\allowbreak{} \(\{C_{2\perp}\mathbin{\Vert} C_{2x}\}\),\allowbreak{} \(\{C_{2\perp}\mathbin{\Vert} \sigma_{da}\}\),\allowbreak{} \(\{C_{2\perp}\mathbin{\Vert} \sigma_{db}\}\)\(\bigr\}\)}{
  \MOOJointRow{\{E\mathbin{\Vert} E\}}{(0,0,1)}{0}{0}{(0,0,0)}{(0,0,0)}
  \MOOJointRow{\{E\mathbin{\Vert} C_{2y}\}}{(0,0,-1)}{0}{0}{(0,0,0)}{(0,0,0)}
}
\MOOJointClass{4}{b}{\(G_{b}=\bigl\{\)\(\{E\mathbin{\Vert} E\}\),\allowbreak{} \(\{E\mathbin{\Vert} C_{2y}\}\),\allowbreak{} \(\{\Theta\mathbin{\Vert} E\}\),\allowbreak{} \(\{\Theta\mathbin{\Vert} C_{2y}\}\),\allowbreak{} \(\{C_{2\perp}\Theta\mathbin{\Vert} C_{2z}\}\),\allowbreak{} \(\{C_{2\perp}\Theta\mathbin{\Vert} C_{2x}\}\),\allowbreak{} \(\{C_{2\perp}\mathbin{\Vert} C_{2z}\}\),\allowbreak{} \(\{C_{2\perp}\mathbin{\Vert} C_{2x}\}\)\(\bigr\}\)}{
  \MOOJointRow{\{E\mathbin{\Vert} E\}}{(0,1,0)}{A}{0}{(0,0,0)}{(0,0,0)}
  \MOOJointRow{\{E\mathbin{\Vert} C_{2z}\}}{(0,-1,0)}{A}{0}{(0,0,0)}{(0,0,0)}
  \MOOJointRow{\{E\mathbin{\Vert} S_{4z}^{-}\}}{(-1,0,0)}{-A}{0}{(0,0,0)}{(0,0,0)}
  \MOOJointRow{\{E\mathbin{\Vert} S_{4z}^{+}\}}{(1,0,0)}{-A}{0}{(0,0,0)}{(0,0,0)}
}
\MOOJointClass{4}{c}{\(G_{c}=\bigl\{\)\(\{E\mathbin{\Vert} E\}\),\allowbreak{} \(\{E\mathbin{\Vert} \sigma_{db}\}\),\allowbreak{} \(\{\Theta\mathbin{\Vert} E\}\),\allowbreak{} \(\{\Theta\mathbin{\Vert} \sigma_{db}\}\),\allowbreak{} \(\{C_{2\perp}\Theta\mathbin{\Vert} C_{2z}\}\),\allowbreak{} \(\{C_{2\perp}\Theta\mathbin{\Vert} \sigma_{da}\}\),\allowbreak{} \(\{C_{2\perp}\mathbin{\Vert} C_{2z}\}\),\allowbreak{} \(\{C_{2\perp}\mathbin{\Vert} \sigma_{da}\}\)\(\bigr\}\)}{
  \MOOJointRow{\{E\mathbin{\Vert} E\}}{(1,-1,0)}{0}{0}{(0,0,P_{1})}{(0,0,0)}
  \MOOJointRow{\{E\mathbin{\Vert} C_{2z}\}}{(-1,1,0)}{0}{0}{(0,0,P_{1})}{(0,0,0)}
  \MOOJointRow{\{E\mathbin{\Vert} S_{4z}^{-}\}}{(1,1,0)}{0}{0}{(0,0,-P_{1})}{(0,0,0)}
  \MOOJointRow{\{E\mathbin{\Vert} S_{4z}^{+}\}}{(-1,-1,0)}{0}{0}{(0,0,-P_{1})}{(0,0,0)}
}
\MOOJointClass{8}{d}{\(G_{d}=\bigl\{\)\(\{E\mathbin{\Vert} E\}\),\allowbreak{} \(\{\Theta\mathbin{\Vert} E\}\),\allowbreak{} \(\{C_{2\perp}\Theta\mathbin{\Vert} C_{2z}\}\),\allowbreak{} \(\{C_{2\perp}\mathbin{\Vert} C_{2z}\}\)\(\bigr\}\)}{
  \MOOJointRow{\{E\mathbin{\Vert} E\}}{(n_{x},n_{y},0)}{A}{0}{(0,0,P_{1})}{(0,0,0)}
  \MOOJointRow{\{E\mathbin{\Vert} C_{2z}\}}{(-n_{x},-n_{y},0)}{A}{0}{(0,0,P_{1})}{(0,0,0)}
  \MOOJointRow{\{E\mathbin{\Vert} S_{4z}^{-}\}}{(-n_{y},n_{x},0)}{-A}{0}{(0,0,-P_{1})}{(0,0,0)}
  \MOOJointRow{\{E\mathbin{\Vert} S_{4z}^{+}\}}{(n_{y},-n_{x},0)}{-A}{0}{(0,0,-P_{1})}{(0,0,0)}
  \MOOJointRow{\{E\mathbin{\Vert} C_{2y}\}}{(-n_{x},n_{y},0)}{A}{0}{(0,0,-P_{1})}{(0,0,0)}
  \MOOJointRow{\{E\mathbin{\Vert} C_{2x}\}}{(n_{x},-n_{y},0)}{A}{0}{(0,0,-P_{1})}{(0,0,0)}
  \MOOJointRow{\{E\mathbin{\Vert} \sigma_{da}\}}{(n_{y},n_{x},0)}{-A}{0}{(0,0,P_{1})}{(0,0,0)}
  \MOOJointRow{\{E\mathbin{\Vert} \sigma_{db}\}}{(-n_{y},-n_{x},0)}{-A}{0}{(0,0,P_{1})}{(0,0,0)}
}
\MOOJointClass{8}{e}{\(G_{e}=\bigl\{\)\(\{E\mathbin{\Vert} E\}\),\allowbreak{} \(\{\Theta\mathbin{\Vert} E\}\),\allowbreak{} \(\{C_{2\perp}\Theta\mathbin{\Vert} C_{2y}\}\),\allowbreak{} \(\{C_{2\perp}\mathbin{\Vert} C_{2y}\}\)\(\bigr\}\)}{
  \MOOJointRow{\{E\mathbin{\Vert} E\}}{(n_{x},0,n_{z})}{A}{0}{(0,P_{1},0)}{(0,0,0)}
  \MOOJointRow{\{E\mathbin{\Vert} C_{2z}\}}{(-n_{x},0,n_{z})}{A}{0}{(0,-P_{1},0)}{(0,0,0)}
  \MOOJointRow{\{E\mathbin{\Vert} S_{4z}^{-}\}}{(0,n_{x},n_{z})}{-A}{0}{(P_{1},0,0)}{(0,0,0)}
  \MOOJointRow{\{E\mathbin{\Vert} S_{4z}^{+}\}}{(0,-n_{x},n_{z})}{-A}{0}{(-P_{1},0,0)}{(0,0,0)}
  \MOOJointRow{\{E\mathbin{\Vert} C_{2y}\}}{(-n_{x},0,-n_{z})}{A}{0}{(0,P_{1},0)}{(0,0,0)}
  \MOOJointRow{\{E\mathbin{\Vert} C_{2x}\}}{(n_{x},0,-n_{z})}{A}{0}{(0,-P_{1},0)}{(0,0,0)}
  \MOOJointRow{\{E\mathbin{\Vert} \sigma_{da}\}}{(0,n_{x},-n_{z})}{-A}{0}{(-P_{1},0,0)}{(0,0,0)}
  \MOOJointRow{\{E\mathbin{\Vert} \sigma_{db}\}}{(0,-n_{x},-n_{z})}{-A}{0}{(P_{1},0,0)}{(0,0,0)}
}
\MOOJointClass{8}{f}{\(G_{f}=\bigl\{\)\(\{E\mathbin{\Vert} E\}\),\allowbreak{} \(\{\Theta\mathbin{\Vert} E\}\),\allowbreak{} \(\{C_{2\perp}\Theta\mathbin{\Vert} \sigma_{db}\}\),\allowbreak{} \(\{C_{2\perp}\mathbin{\Vert} \sigma_{db}\}\)\(\bigr\}\)}{
  \MOOJointRow{\{E\mathbin{\Vert} E\}}{(n_{x},n_{x},n_{z})}{0}{0}{(P_{2},P_{2},P_{1})}{(0,0,0)}
  \MOOJointRow{\{E\mathbin{\Vert} C_{2z}\}}{(-n_{x},-n_{x},n_{z})}{0}{0}{(-P_{2},-P_{2},P_{1})}{(0,0,0)}
  \MOOJointRow{\{E\mathbin{\Vert} S_{4z}^{-}\}}{(-n_{x},n_{x},n_{z})}{0}{0}{(P_{2},-P_{2},-P_{1})}{(0,0,0)}
  \MOOJointRow{\{E\mathbin{\Vert} S_{4z}^{+}\}}{(n_{x},-n_{x},n_{z})}{0}{0}{(-P_{2},P_{2},-P_{1})}{(0,0,0)}
  \MOOJointRow{\{E\mathbin{\Vert} C_{2y}\}}{(-n_{x},n_{x},-n_{z})}{0}{0}{(-P_{2},P_{2},-P_{1})}{(0,0,0)}
  \MOOJointRow{\{E\mathbin{\Vert} C_{2x}\}}{(n_{x},-n_{x},-n_{z})}{0}{0}{(P_{2},-P_{2},-P_{1})}{(0,0,0)}
  \MOOJointRow{\{E\mathbin{\Vert} \sigma_{da}\}}{(n_{x},n_{x},-n_{z})}{0}{0}{(-P_{2},-P_{2},P_{1})}{(0,0,0)}
  \MOOJointRow{\{E\mathbin{\Vert} \sigma_{db}\}}{(-n_{x},-n_{x},-n_{z})}{0}{0}{(P_{2},P_{2},P_{1})}{(0,0,0)}
}
\MOOJointClass{16}{g}{\(G_{g}=\bigl\{\)\(\{E\mathbin{\Vert} E\}\),\allowbreak{} \(\{\Theta\mathbin{\Vert} E\}\)\(\bigr\}\)}{
  \MOOJointRow{\{E\mathbin{\Vert} E\}}{(n_{x},n_{y},n_{z})}{A}{0}{(P_{3},P_{2},P_{1})}{(0,0,0)}
  \MOOJointRow{\{E\mathbin{\Vert} C_{2z}\}}{(-n_{x},-n_{y},n_{z})}{A}{0}{(-P_{3},-P_{2},P_{1})}{(0,0,0)}
  \MOOJointRow{\{E\mathbin{\Vert} S_{4z}^{-}\}}{(-n_{y},n_{x},n_{z})}{-A}{0}{(P_{2},-P_{3},-P_{1})}{(0,0,0)}
  \MOOJointRow{\{E\mathbin{\Vert} S_{4z}^{+}\}}{(n_{y},-n_{x},n_{z})}{-A}{0}{(-P_{2},P_{3},-P_{1})}{(0,0,0)}
  \MOOJointRow{\{E\mathbin{\Vert} C_{2y}\}}{(-n_{x},n_{y},-n_{z})}{A}{0}{(-P_{3},P_{2},-P_{1})}{(0,0,0)}
  \MOOJointRow{\{E\mathbin{\Vert} C_{2x}\}}{(n_{x},-n_{y},-n_{z})}{A}{0}{(P_{3},-P_{2},-P_{1})}{(0,0,0)}
  \MOOJointRow{\{E\mathbin{\Vert} \sigma_{da}\}}{(n_{y},n_{x},-n_{z})}{-A}{0}{(-P_{2},-P_{3},P_{1})}{(0,0,0)}
  \MOOJointRow{\{E\mathbin{\Vert} \sigma_{db}\}}{(-n_{y},-n_{x},-n_{z})}{-A}{0}{(P_{2},P_{3},P_{1})}{(0,0,0)}
  \MOOJointRow{\{C_{2\perp}\Theta\mathbin{\Vert} E\}}{(-n_{x},-n_{y},-n_{z})}{A}{0}{(P_{3},P_{2},P_{1})}{(0,0,0)}
  \MOOJointRow{\{C_{2\perp}\Theta\mathbin{\Vert} C_{2z}\}}{(n_{x},n_{y},-n_{z})}{A}{0}{(-P_{3},-P_{2},P_{1})}{(0,0,0)}
  \MOOJointRow{\{C_{2\perp}\Theta\mathbin{\Vert} S_{4z}^{-}\}}{(n_{y},-n_{x},-n_{z})}{-A}{0}{(P_{2},-P_{3},-P_{1})}{(0,0,0)}
  \MOOJointRow{\{C_{2\perp}\Theta\mathbin{\Vert} S_{4z}^{+}\}}{(-n_{y},n_{x},-n_{z})}{-A}{0}{(-P_{2},P_{3},-P_{1})}{(0,0,0)}
  \MOOJointRow{\{C_{2\perp}\Theta\mathbin{\Vert} C_{2y}\}}{(n_{x},-n_{y},n_{z})}{A}{0}{(-P_{3},P_{2},-P_{1})}{(0,0,0)}
  \MOOJointRow{\{C_{2\perp}\Theta\mathbin{\Vert} C_{2x}\}}{(-n_{x},n_{y},n_{z})}{A}{0}{(P_{3},-P_{2},-P_{1})}{(0,0,0)}
  \MOOJointRow{\{C_{2\perp}\Theta\mathbin{\Vert} \sigma_{da}\}}{(-n_{y},-n_{x},n_{z})}{-A}{0}{(-P_{2},-P_{3},P_{1})}{(0,0,0)}
  \MOOJointRow{\{C_{2\perp}\Theta\mathbin{\Vert} \sigma_{db}\}}{(n_{y},n_{x},n_{z})}{-A}{0}{(P_{2},P_{3},P_{1})}{(0,0,0)}
}
\MOOJointEndTable

\MOOJointTable{Wyckoff MOOs and tensorial forms for \mbox{\texttt{115.1.1.1.L}}, \mbox{\texttt{116.1.1.1.L}}, \mbox{\texttt{117.1.1.1.L}}, \mbox{\texttt{118.1.1.1.L}}, \mbox{\texttt{119.1.1.1.L}}, \mbox{\texttt{120.1.1.1.L}}}{tab:magnetic-orientation-067,tab:moo-responses-067}
\MOOJointClass{2}{a}{\(G_{a}=\bigl\{\)\(\{E\mathbin{\Vert} E\}\),\allowbreak{} \(\{E\mathbin{\Vert} C_{2z}\}\),\allowbreak{} \(\{E\mathbin{\Vert} S_{4z}^{-}\}\),\allowbreak{} \(\{E\mathbin{\Vert} S_{4z}^{+}\}\),\allowbreak{} \(\{C_{2\perp}\Theta\mathbin{\Vert} \sigma_{y}\}\),\allowbreak{} \(\{C_{2\perp}\Theta\mathbin{\Vert} \sigma_{x}\}\),\allowbreak{} \(\{C_{2\perp}\Theta\mathbin{\Vert} C_{2a}\}\),\allowbreak{} \(\{C_{2\perp}\Theta\mathbin{\Vert} C_{2b}\}\)\(\bigr\}\)}{
  \MOOJointRow{\{E\mathbin{\Vert} E\}}{(0,0,1)}{0}{0}{(0,0,0)}{(0,0,M_{1})}
  \MOOJointRow{\{E\mathbin{\Vert} \sigma_{y}\}}{(0,0,-1)}{0}{0}{(0,0,0)}{(0,0,-M_{1})}
}
\MOOJointClass{4}{b}{\(G_{b}=\bigl\{\)\(\{E\mathbin{\Vert} E\}\),\allowbreak{} \(\{E\mathbin{\Vert} C_{2a}\}\),\allowbreak{} \(\{C_{2\perp}\Theta\mathbin{\Vert} C_{2z}\}\),\allowbreak{} \(\{C_{2\perp}\Theta\mathbin{\Vert} C_{2b}\}\)\(\bigr\}\)}{
  \MOOJointRow{\{E\mathbin{\Vert} E\}}{(1,1,0)}{A}{0}{(0,0,0)}{(M_{1},M_{1},0)}
  \MOOJointRow{\{E\mathbin{\Vert} C_{2z}\}}{(-1,-1,0)}{A}{0}{(0,0,0)}{(-M_{1},-M_{1},0)}
  \MOOJointRow{\{E\mathbin{\Vert} S_{4z}^{-}\}}{(-1,1,0)}{-A}{0}{(0,0,0)}{(-M_{1},M_{1},0)}
  \MOOJointRow{\{E\mathbin{\Vert} S_{4z}^{+}\}}{(1,-1,0)}{-A}{0}{(0,0,0)}{(M_{1},-M_{1},0)}
}
\MOOJointClass{4}{c}{\(G_{c}=\bigl\{\)\(\{E\mathbin{\Vert} E\}\),\allowbreak{} \(\{E\mathbin{\Vert} \sigma_{y}\}\),\allowbreak{} \(\{C_{2\perp}\Theta\mathbin{\Vert} C_{2z}\}\),\allowbreak{} \(\{C_{2\perp}\Theta\mathbin{\Vert} \sigma_{x}\}\)\(\bigr\}\)}{
  \MOOJointRow{\{E\mathbin{\Vert} E\}}{(0,1,0)}{0}{0}{(0,0,P_{1})}{(0,M_{1},0)}
  \MOOJointRow{\{E\mathbin{\Vert} C_{2z}\}}{(0,-1,0)}{0}{0}{(0,0,P_{1})}{(0,-M_{1},0)}
  \MOOJointRow{\{E\mathbin{\Vert} S_{4z}^{-}\}}{(-1,0,0)}{0}{0}{(0,0,-P_{1})}{(-M_{1},0,0)}
  \MOOJointRow{\{E\mathbin{\Vert} S_{4z}^{+}\}}{(1,0,0)}{0}{0}{(0,0,-P_{1})}{(M_{1},0,0)}
}
\MOOJointClass{8}{d}{\(G_{d}=\bigl\{\)\(\{E\mathbin{\Vert} E\}\),\allowbreak{} \(\{C_{2\perp}\Theta\mathbin{\Vert} C_{2z}\}\)\(\bigr\}\)}{
  \MOOJointRow{\{E\mathbin{\Vert} E\}}{(n_{x},n_{y},0)}{A}{0}{(0,0,P_{1})}{(M_{2},M_{1},0)}
  \MOOJointRow{\{E\mathbin{\Vert} C_{2z}\}}{(-n_{x},-n_{y},0)}{A}{0}{(0,0,P_{1})}{(-M_{2},-M_{1},0)}
  \MOOJointRow{\{E\mathbin{\Vert} S_{4z}^{-}\}}{(-n_{y},n_{x},0)}{-A}{0}{(0,0,-P_{1})}{(-M_{1},M_{2},0)}
  \MOOJointRow{\{E\mathbin{\Vert} S_{4z}^{+}\}}{(n_{y},-n_{x},0)}{-A}{0}{(0,0,-P_{1})}{(M_{1},-M_{2},0)}
  \MOOJointRow{\{E\mathbin{\Vert} \sigma_{y}\}}{(-n_{x},n_{y},0)}{-A}{0}{(0,0,P_{1})}{(-M_{2},M_{1},0)}
  \MOOJointRow{\{E\mathbin{\Vert} \sigma_{x}\}}{(n_{x},-n_{y},0)}{-A}{0}{(0,0,P_{1})}{(M_{2},-M_{1},0)}
  \MOOJointRow{\{E\mathbin{\Vert} C_{2a}\}}{(n_{y},n_{x},0)}{A}{0}{(0,0,-P_{1})}{(M_{1},M_{2},0)}
  \MOOJointRow{\{E\mathbin{\Vert} C_{2b}\}}{(-n_{y},-n_{x},0)}{A}{0}{(0,0,-P_{1})}{(-M_{1},-M_{2},0)}
}
\MOOJointClass{8}{e}{\(G_{e}=\bigl\{\)\(\{E\mathbin{\Vert} E\}\),\allowbreak{} \(\{C_{2\perp}\Theta\mathbin{\Vert} C_{2a}\}\)\(\bigr\}\)}{
  \MOOJointRow{\{E\mathbin{\Vert} E\}}{(n_{x},-n_{x},n_{z})}{A}{0}{(P_{1},P_{1},0)}{(-M_{2},M_{2},M_{1})}
  \MOOJointRow{\{E\mathbin{\Vert} C_{2z}\}}{(-n_{x},n_{x},n_{z})}{A}{0}{(-P_{1},-P_{1},0)}{(M_{2},-M_{2},M_{1})}
  \MOOJointRow{\{E\mathbin{\Vert} S_{4z}^{-}\}}{(n_{x},n_{x},n_{z})}{-A}{0}{(P_{1},-P_{1},0)}{(-M_{2},-M_{2},M_{1})}
  \MOOJointRow{\{E\mathbin{\Vert} S_{4z}^{+}\}}{(-n_{x},-n_{x},n_{z})}{-A}{0}{(-P_{1},P_{1},0)}{(M_{2},M_{2},M_{1})}
  \MOOJointRow{\{E\mathbin{\Vert} \sigma_{y}\}}{(-n_{x},-n_{x},-n_{z})}{-A}{0}{(P_{1},-P_{1},0)}{(M_{2},M_{2},-M_{1})}
  \MOOJointRow{\{E\mathbin{\Vert} \sigma_{x}\}}{(n_{x},n_{x},-n_{z})}{-A}{0}{(-P_{1},P_{1},0)}{(-M_{2},-M_{2},-M_{1})}
  \MOOJointRow{\{E\mathbin{\Vert} C_{2a}\}}{(-n_{x},n_{x},-n_{z})}{A}{0}{(P_{1},P_{1},0)}{(M_{2},-M_{2},-M_{1})}
  \MOOJointRow{\{E\mathbin{\Vert} C_{2b}\}}{(n_{x},-n_{x},-n_{z})}{A}{0}{(-P_{1},-P_{1},0)}{(-M_{2},M_{2},-M_{1})}
}
\MOOJointClass{8}{f}{\(G_{f}=\bigl\{\)\(\{E\mathbin{\Vert} E\}\),\allowbreak{} \(\{C_{2\perp}\Theta\mathbin{\Vert} \sigma_{y}\}\)\(\bigr\}\)}{
  \MOOJointRow{\{E\mathbin{\Vert} E\}}{(n_{x},0,n_{z})}{0}{B}{(P_{2},0,P_{1})}{(M_{2},0,M_{1})}
  \MOOJointRow{\{E\mathbin{\Vert} C_{2z}\}}{(-n_{x},0,n_{z})}{0}{B}{(-P_{2},0,P_{1})}{(-M_{2},0,M_{1})}
  \MOOJointRow{\{E\mathbin{\Vert} S_{4z}^{-}\}}{(0,n_{x},n_{z})}{0}{-B}{(0,-P_{2},-P_{1})}{(0,M_{2},M_{1})}
  \MOOJointRow{\{E\mathbin{\Vert} S_{4z}^{+}\}}{(0,-n_{x},n_{z})}{0}{-B}{(0,P_{2},-P_{1})}{(0,-M_{2},M_{1})}
  \MOOJointRow{\{E\mathbin{\Vert} \sigma_{y}\}}{(-n_{x},0,-n_{z})}{0}{-B}{(P_{2},0,P_{1})}{(-M_{2},0,-M_{1})}
  \MOOJointRow{\{E\mathbin{\Vert} \sigma_{x}\}}{(n_{x},0,-n_{z})}{0}{-B}{(-P_{2},0,P_{1})}{(M_{2},0,-M_{1})}
  \MOOJointRow{\{E\mathbin{\Vert} C_{2a}\}}{(0,n_{x},-n_{z})}{0}{B}{(0,P_{2},-P_{1})}{(0,M_{2},-M_{1})}
  \MOOJointRow{\{E\mathbin{\Vert} C_{2b}\}}{(0,-n_{x},-n_{z})}{0}{B}{(0,-P_{2},-P_{1})}{(0,-M_{2},-M_{1})}
}
\MOOJointClass{16}{g}{\(G_{g}=\bigl\{\)\(\{E\mathbin{\Vert} E\}\)\(\bigr\}\)}{
  \MOOJointRow{\{E\mathbin{\Vert} E\}}{(n_{x},n_{y},n_{z})}{A}{B}{(P_{3},P_{2},P_{1})}{(M_{3},M_{2},M_{1})}
  \MOOJointRow{\{E\mathbin{\Vert} C_{2z}\}}{(-n_{x},-n_{y},n_{z})}{A}{B}{(-P_{3},-P_{2},P_{1})}{(-M_{3},-M_{2},M_{1})}
  \MOOJointRow{\{E\mathbin{\Vert} S_{4z}^{-}\}}{(-n_{y},n_{x},n_{z})}{-A}{-B}{(P_{2},-P_{3},-P_{1})}{(-M_{2},M_{3},M_{1})}
  \MOOJointRow{\{E\mathbin{\Vert} S_{4z}^{+}\}}{(n_{y},-n_{x},n_{z})}{-A}{-B}{(-P_{2},P_{3},-P_{1})}{(M_{2},-M_{3},M_{1})}
  \MOOJointRow{\{E\mathbin{\Vert} \sigma_{y}\}}{(-n_{x},n_{y},-n_{z})}{-A}{-B}{(P_{3},-P_{2},P_{1})}{(-M_{3},M_{2},-M_{1})}
  \MOOJointRow{\{E\mathbin{\Vert} \sigma_{x}\}}{(n_{x},-n_{y},-n_{z})}{-A}{-B}{(-P_{3},P_{2},P_{1})}{(M_{3},-M_{2},-M_{1})}
  \MOOJointRow{\{E\mathbin{\Vert} C_{2a}\}}{(n_{y},n_{x},-n_{z})}{A}{B}{(P_{2},P_{3},-P_{1})}{(M_{2},M_{3},-M_{1})}
  \MOOJointRow{\{E\mathbin{\Vert} C_{2b}\}}{(-n_{y},-n_{x},-n_{z})}{A}{B}{(-P_{2},-P_{3},-P_{1})}{(-M_{2},-M_{3},-M_{1})}
  \MOOJointRow{\{C_{2\perp}\Theta\mathbin{\Vert} E\}}{(-n_{x},-n_{y},-n_{z})}{A}{-B}{(P_{3},P_{2},P_{1})}{(-M_{3},-M_{2},-M_{1})}
  \MOOJointRow{\{C_{2\perp}\Theta\mathbin{\Vert} C_{2z}\}}{(n_{x},n_{y},-n_{z})}{A}{-B}{(-P_{3},-P_{2},P_{1})}{(M_{3},M_{2},-M_{1})}
  \MOOJointRow{\{C_{2\perp}\Theta\mathbin{\Vert} S_{4z}^{-}\}}{(n_{y},-n_{x},-n_{z})}{-A}{B}{(P_{2},-P_{3},-P_{1})}{(M_{2},-M_{3},-M_{1})}
  \MOOJointRow{\{C_{2\perp}\Theta\mathbin{\Vert} S_{4z}^{+}\}}{(-n_{y},n_{x},-n_{z})}{-A}{B}{(-P_{2},P_{3},-P_{1})}{(-M_{2},M_{3},-M_{1})}
  \MOOJointRow{\{C_{2\perp}\Theta\mathbin{\Vert} \sigma_{y}\}}{(n_{x},-n_{y},n_{z})}{-A}{B}{(P_{3},-P_{2},P_{1})}{(M_{3},-M_{2},M_{1})}
  \MOOJointRow{\{C_{2\perp}\Theta\mathbin{\Vert} \sigma_{x}\}}{(-n_{x},n_{y},n_{z})}{-A}{B}{(-P_{3},P_{2},P_{1})}{(-M_{3},M_{2},M_{1})}
  \MOOJointRow{\{C_{2\perp}\Theta\mathbin{\Vert} C_{2a}\}}{(-n_{y},-n_{x},n_{z})}{A}{-B}{(P_{2},P_{3},-P_{1})}{(-M_{2},-M_{3},M_{1})}
  \MOOJointRow{\{C_{2\perp}\Theta\mathbin{\Vert} C_{2b}\}}{(n_{y},n_{x},n_{z})}{A}{-B}{(-P_{2},-P_{3},-P_{1})}{(M_{2},M_{3},M_{1})}
}
\MOOJointEndTable

\MOOJointTable{Wyckoff MOOs and tensorial forms for \mbox{\texttt{115.1.2.1.L}}, \mbox{\texttt{116.1.2.1.L}}, \mbox{\texttt{117.1.2.1.L}}, \mbox{\texttt{118.1.2.1.L}}, \mbox{\texttt{119.1.2.1.L}}, \mbox{\texttt{120.1.2.1.L}}}{tab:magnetic-orientation-068,tab:moo-responses-068}
\MOOJointClass{2}{a}{\(G_{a}=\bigl\{\)\(\{E\mathbin{\Vert} E\}\),\allowbreak{} \(\{E\mathbin{\Vert} C_{2z}\}\),\allowbreak{} \(\{E\mathbin{\Vert} S_{4z}^{-}\}\),\allowbreak{} \(\{E\mathbin{\Vert} S_{4z}^{+}\}\),\allowbreak{} \(\{C_{2\perp}\mathbin{\Vert} \sigma_{y}\}\),\allowbreak{} \(\{C_{2\perp}\mathbin{\Vert} \sigma_{x}\}\),\allowbreak{} \(\{C_{2\perp}\mathbin{\Vert} C_{2a}\}\),\allowbreak{} \(\{C_{2\perp}\mathbin{\Vert} C_{2b}\}\)\(\bigr\}\)}{
  \MOOJointRow{\{E\mathbin{\Vert} E\}}{(0,0,1)}{0}{0}{(0,0,0)}{(0,0,0)}
  \MOOJointRow{\{\Theta\mathbin{\Vert} \sigma_{y}\}}{(0,0,-1)}{0}{0}{(0,0,0)}{(0,0,0)}
}
\MOOJointClass{4}{b}{\(G_{b}=\bigl\{\)\(\{E\mathbin{\Vert} E\}\),\allowbreak{} \(\{\Theta\mathbin{\Vert} C_{2a}\}\),\allowbreak{} \(\{C_{2\perp}\Theta\mathbin{\Vert} C_{2z}\}\),\allowbreak{} \(\{C_{2\perp}\mathbin{\Vert} C_{2b}\}\)\(\bigr\}\)}{
  \MOOJointRow{\{E\mathbin{\Vert} E\}}{(1,1,0)}{A}{0}{(0,0,0)}{(-M_{1},M_{1},0)}
  \MOOJointRow{\{E\mathbin{\Vert} C_{2z}\}}{(-1,-1,0)}{A}{0}{(0,0,0)}{(M_{1},-M_{1},0)}
  \MOOJointRow{\{E\mathbin{\Vert} S_{4z}^{-}\}}{(-1,1,0)}{-A}{0}{(0,0,0)}{(-M_{1},-M_{1},0)}
  \MOOJointRow{\{E\mathbin{\Vert} S_{4z}^{+}\}}{(1,-1,0)}{-A}{0}{(0,0,0)}{(M_{1},M_{1},0)}
}
\MOOJointClass{4}{c}{\(G_{c}=\bigl\{\)\(\{E\mathbin{\Vert} E\}\),\allowbreak{} \(\{\Theta\mathbin{\Vert} \sigma_{y}\}\),\allowbreak{} \(\{C_{2\perp}\Theta\mathbin{\Vert} C_{2z}\}\),\allowbreak{} \(\{C_{2\perp}\mathbin{\Vert} \sigma_{x}\}\)\(\bigr\}\)}{
  \MOOJointRow{\{E\mathbin{\Vert} E\}}{(0,1,0)}{0}{0}{(0,0,P_{1})}{(M_{1},0,0)}
  \MOOJointRow{\{E\mathbin{\Vert} C_{2z}\}}{(0,-1,0)}{0}{0}{(0,0,P_{1})}{(-M_{1},0,0)}
  \MOOJointRow{\{E\mathbin{\Vert} S_{4z}^{-}\}}{(-1,0,0)}{0}{0}{(0,0,-P_{1})}{(0,M_{1},0)}
  \MOOJointRow{\{E\mathbin{\Vert} S_{4z}^{+}\}}{(1,0,0)}{0}{0}{(0,0,-P_{1})}{(0,-M_{1},0)}
}
\MOOJointClass{8}{d}{\(G_{d}=\bigl\{\)\(\{E\mathbin{\Vert} E\}\),\allowbreak{} \(\{C_{2\perp}\Theta\mathbin{\Vert} C_{2z}\}\)\(\bigr\}\)}{
  \MOOJointRow{\{E\mathbin{\Vert} E\}}{(n_{x},n_{y},0)}{A}{0}{(0,0,P_{1})}{(M_{2},M_{1},0)}
  \MOOJointRow{\{E\mathbin{\Vert} C_{2z}\}}{(-n_{x},-n_{y},0)}{A}{0}{(0,0,P_{1})}{(-M_{2},-M_{1},0)}
  \MOOJointRow{\{E\mathbin{\Vert} S_{4z}^{-}\}}{(-n_{y},n_{x},0)}{-A}{0}{(0,0,-P_{1})}{(-M_{1},M_{2},0)}
  \MOOJointRow{\{E\mathbin{\Vert} S_{4z}^{+}\}}{(n_{y},-n_{x},0)}{-A}{0}{(0,0,-P_{1})}{(M_{1},-M_{2},0)}
  \MOOJointRow{\{\Theta\mathbin{\Vert} \sigma_{y}\}}{(-n_{x},n_{y},0)}{-A}{0}{(0,0,P_{1})}{(M_{2},-M_{1},0)}
  \MOOJointRow{\{\Theta\mathbin{\Vert} \sigma_{x}\}}{(n_{x},-n_{y},0)}{-A}{0}{(0,0,P_{1})}{(-M_{2},M_{1},0)}
  \MOOJointRow{\{\Theta\mathbin{\Vert} C_{2a}\}}{(n_{y},n_{x},0)}{A}{0}{(0,0,-P_{1})}{(-M_{1},-M_{2},0)}
  \MOOJointRow{\{\Theta\mathbin{\Vert} C_{2b}\}}{(-n_{y},-n_{x},0)}{A}{0}{(0,0,-P_{1})}{(M_{1},M_{2},0)}
}
\MOOJointClass{8}{e}{\(G_{e}=\bigl\{\)\(\{E\mathbin{\Vert} E\}\),\allowbreak{} \(\{C_{2\perp}\mathbin{\Vert} C_{2a}\}\)\(\bigr\}\)}{
  \MOOJointRow{\{E\mathbin{\Vert} E\}}{(n_{x},-n_{x},n_{z})}{A}{B}{(P_{1},P_{1},0)}{(M_{1},M_{1},0)}
  \MOOJointRow{\{E\mathbin{\Vert} C_{2z}\}}{(-n_{x},n_{x},n_{z})}{A}{B}{(-P_{1},-P_{1},0)}{(-M_{1},-M_{1},0)}
  \MOOJointRow{\{E\mathbin{\Vert} S_{4z}^{-}\}}{(n_{x},n_{x},n_{z})}{-A}{-B}{(P_{1},-P_{1},0)}{(-M_{1},M_{1},0)}
  \MOOJointRow{\{E\mathbin{\Vert} S_{4z}^{+}\}}{(-n_{x},-n_{x},n_{z})}{-A}{-B}{(-P_{1},P_{1},0)}{(M_{1},-M_{1},0)}
  \MOOJointRow{\{\Theta\mathbin{\Vert} \sigma_{y}\}}{(-n_{x},-n_{x},-n_{z})}{-A}{B}{(P_{1},-P_{1},0)}{(M_{1},-M_{1},0)}
  \MOOJointRow{\{\Theta\mathbin{\Vert} \sigma_{x}\}}{(n_{x},n_{x},-n_{z})}{-A}{B}{(-P_{1},P_{1},0)}{(-M_{1},M_{1},0)}
  \MOOJointRow{\{\Theta\mathbin{\Vert} C_{2a}\}}{(-n_{x},n_{x},-n_{z})}{A}{-B}{(P_{1},P_{1},0)}{(-M_{1},-M_{1},0)}
  \MOOJointRow{\{\Theta\mathbin{\Vert} C_{2b}\}}{(n_{x},-n_{x},-n_{z})}{A}{-B}{(-P_{1},-P_{1},0)}{(M_{1},M_{1},0)}
}
\MOOJointClass{8}{f}{\(G_{f}=\bigl\{\)\(\{E\mathbin{\Vert} E\}\),\allowbreak{} \(\{C_{2\perp}\mathbin{\Vert} \sigma_{y}\}\)\(\bigr\}\)}{
  \MOOJointRow{\{E\mathbin{\Vert} E\}}{(n_{x},0,n_{z})}{0}{0}{(P_{2},0,P_{1})}{(0,M_{1},0)}
  \MOOJointRow{\{E\mathbin{\Vert} C_{2z}\}}{(-n_{x},0,n_{z})}{0}{0}{(-P_{2},0,P_{1})}{(0,-M_{1},0)}
  \MOOJointRow{\{E\mathbin{\Vert} S_{4z}^{-}\}}{(0,n_{x},n_{z})}{0}{0}{(0,-P_{2},-P_{1})}{(-M_{1},0,0)}
  \MOOJointRow{\{E\mathbin{\Vert} S_{4z}^{+}\}}{(0,-n_{x},n_{z})}{0}{0}{(0,P_{2},-P_{1})}{(M_{1},0,0)}
  \MOOJointRow{\{\Theta\mathbin{\Vert} \sigma_{y}\}}{(-n_{x},0,-n_{z})}{0}{0}{(P_{2},0,P_{1})}{(0,-M_{1},0)}
  \MOOJointRow{\{\Theta\mathbin{\Vert} \sigma_{x}\}}{(n_{x},0,-n_{z})}{0}{0}{(-P_{2},0,P_{1})}{(0,M_{1},0)}
  \MOOJointRow{\{\Theta\mathbin{\Vert} C_{2a}\}}{(0,n_{x},-n_{z})}{0}{0}{(0,P_{2},-P_{1})}{(-M_{1},0,0)}
  \MOOJointRow{\{\Theta\mathbin{\Vert} C_{2b}\}}{(0,-n_{x},-n_{z})}{0}{0}{(0,-P_{2},-P_{1})}{(M_{1},0,0)}
}
\MOOJointClass{16}{g}{\(G_{g}=\bigl\{\)\(\{E\mathbin{\Vert} E\}\)\(\bigr\}\)}{
  \MOOJointRow{\{E\mathbin{\Vert} E\}}{(n_{x},n_{y},n_{z})}{A}{B}{(P_{3},P_{2},P_{1})}{(M_{3},M_{2},M_{1})}
  \MOOJointRow{\{E\mathbin{\Vert} C_{2z}\}}{(-n_{x},-n_{y},n_{z})}{A}{B}{(-P_{3},-P_{2},P_{1})}{(-M_{3},-M_{2},M_{1})}
  \MOOJointRow{\{E\mathbin{\Vert} S_{4z}^{-}\}}{(-n_{y},n_{x},n_{z})}{-A}{-B}{(P_{2},-P_{3},-P_{1})}{(-M_{2},M_{3},M_{1})}
  \MOOJointRow{\{E\mathbin{\Vert} S_{4z}^{+}\}}{(n_{y},-n_{x},n_{z})}{-A}{-B}{(-P_{2},P_{3},-P_{1})}{(M_{2},-M_{3},M_{1})}
  \MOOJointRow{\{\Theta\mathbin{\Vert} \sigma_{y}\}}{(-n_{x},n_{y},-n_{z})}{-A}{B}{(P_{3},-P_{2},P_{1})}{(M_{3},-M_{2},M_{1})}
  \MOOJointRow{\{\Theta\mathbin{\Vert} \sigma_{x}\}}{(n_{x},-n_{y},-n_{z})}{-A}{B}{(-P_{3},P_{2},P_{1})}{(-M_{3},M_{2},M_{1})}
  \MOOJointRow{\{\Theta\mathbin{\Vert} C_{2a}\}}{(n_{y},n_{x},-n_{z})}{A}{-B}{(P_{2},P_{3},-P_{1})}{(-M_{2},-M_{3},M_{1})}
  \MOOJointRow{\{\Theta\mathbin{\Vert} C_{2b}\}}{(-n_{y},-n_{x},-n_{z})}{A}{-B}{(-P_{2},-P_{3},-P_{1})}{(M_{2},M_{3},M_{1})}
  \MOOJointRow{\{C_{2\perp}\Theta\mathbin{\Vert} E\}}{(-n_{x},-n_{y},-n_{z})}{A}{-B}{(P_{3},P_{2},P_{1})}{(-M_{3},-M_{2},-M_{1})}
  \MOOJointRow{\{C_{2\perp}\Theta\mathbin{\Vert} C_{2z}\}}{(n_{x},n_{y},-n_{z})}{A}{-B}{(-P_{3},-P_{2},P_{1})}{(M_{3},M_{2},-M_{1})}
  \MOOJointRow{\{C_{2\perp}\Theta\mathbin{\Vert} S_{4z}^{-}\}}{(n_{y},-n_{x},-n_{z})}{-A}{B}{(P_{2},-P_{3},-P_{1})}{(M_{2},-M_{3},-M_{1})}
  \MOOJointRow{\{C_{2\perp}\Theta\mathbin{\Vert} S_{4z}^{+}\}}{(-n_{y},n_{x},-n_{z})}{-A}{B}{(-P_{2},P_{3},-P_{1})}{(-M_{2},M_{3},-M_{1})}
  \MOOJointRow{\{C_{2\perp}\mathbin{\Vert} \sigma_{y}\}}{(n_{x},-n_{y},n_{z})}{-A}{-B}{(P_{3},-P_{2},P_{1})}{(-M_{3},M_{2},-M_{1})}
  \MOOJointRow{\{C_{2\perp}\mathbin{\Vert} \sigma_{x}\}}{(-n_{x},n_{y},n_{z})}{-A}{-B}{(-P_{3},P_{2},P_{1})}{(M_{3},-M_{2},-M_{1})}
  \MOOJointRow{\{C_{2\perp}\mathbin{\Vert} C_{2a}\}}{(-n_{y},-n_{x},n_{z})}{A}{B}{(P_{2},P_{3},-P_{1})}{(M_{2},M_{3},-M_{1})}
  \MOOJointRow{\{C_{2\perp}\mathbin{\Vert} C_{2b}\}}{(n_{y},n_{x},n_{z})}{A}{B}{(-P_{2},-P_{3},-P_{1})}{(-M_{2},-M_{3},-M_{1})}
}
\MOOJointEndTable

\MOOJointTable{Wyckoff MOOs and tensorial forms for \mbox{\texttt{115.1.2.2.L}}, \mbox{\texttt{116.1.2.2.L}}, \mbox{\texttt{117.1.2.2.L}}, \mbox{\texttt{118.1.2.2.L}}, \mbox{\texttt{119.1.2.2.L}}, \mbox{\texttt{120.1.2.2.L}}}{tab:magnetic-orientation-069,tab:moo-responses-069}
\MOOJointClass{2}{a}{\(G_{a}=\bigl\{\)\(\{E\mathbin{\Vert} E\}\),\allowbreak{} \(\{E\mathbin{\Vert} C_{2z}\}\),\allowbreak{} \(\{\Theta\mathbin{\Vert} S_{4z}^{-}\}\),\allowbreak{} \(\{\Theta\mathbin{\Vert} S_{4z}^{+}\}\),\allowbreak{} \(\{C_{2\perp}\Theta\mathbin{\Vert} \sigma_{y}\}\),\allowbreak{} \(\{C_{2\perp}\Theta\mathbin{\Vert} \sigma_{x}\}\),\allowbreak{} \(\{C_{2\perp}\mathbin{\Vert} C_{2b}\}\),\allowbreak{} \(\{C_{2\perp}\mathbin{\Vert} C_{2a}\}\)\(\bigr\}\)}{
  \MOOJointRow{\{E\mathbin{\Vert} E\}}{(0,0,1)}{0}{B}{(0,0,0)}{(0,0,0)}
  \MOOJointRow{\{E\mathbin{\Vert} \sigma_{y}\}}{(0,0,-1)}{0}{-B}{(0,0,0)}{(0,0,0)}
}
\MOOJointClass{4}{b}{\(G_{b}=\bigl\{\)\(\{E\mathbin{\Vert} E\}\),\allowbreak{} \(\{\Theta\mathbin{\Vert} C_{2b}\}\),\allowbreak{} \(\{C_{2\perp}\Theta\mathbin{\Vert} C_{2z}\}\),\allowbreak{} \(\{C_{2\perp}\mathbin{\Vert} C_{2a}\}\)\(\bigr\}\)}{
  \MOOJointRow{\{E\mathbin{\Vert} E\}}{(1,-1,0)}{A}{0}{(0,0,0)}{(M_{1},M_{1},0)}
  \MOOJointRow{\{E\mathbin{\Vert} C_{2z}\}}{(-1,1,0)}{A}{0}{(0,0,0)}{(-M_{1},-M_{1},0)}
  \MOOJointRow{\{E\mathbin{\Vert} \sigma_{y}\}}{(-1,-1,0)}{-A}{0}{(0,0,0)}{(-M_{1},M_{1},0)}
  \MOOJointRow{\{E\mathbin{\Vert} \sigma_{x}\}}{(1,1,0)}{-A}{0}{(0,0,0)}{(M_{1},-M_{1},0)}
}
\MOOJointClass{4}{c}{\(G_{c}=\bigl\{\)\(\{E\mathbin{\Vert} E\}\),\allowbreak{} \(\{E\mathbin{\Vert} \sigma_{x}\}\),\allowbreak{} \(\{C_{2\perp}\Theta\mathbin{\Vert} C_{2z}\}\),\allowbreak{} \(\{C_{2\perp}\Theta\mathbin{\Vert} \sigma_{y}\}\)\(\bigr\}\)}{
  \MOOJointRow{\{E\mathbin{\Vert} E\}}{(1,0,0)}{0}{0}{(0,0,P_{1})}{(M_{1},0,0)}
  \MOOJointRow{\{E\mathbin{\Vert} C_{2z}\}}{(-1,0,0)}{0}{0}{(0,0,P_{1})}{(-M_{1},0,0)}
  \MOOJointRow{\{\Theta\mathbin{\Vert} S_{4z}^{-}\}}{(0,1,0)}{0}{0}{(0,0,-P_{1})}{(0,-M_{1},0)}
  \MOOJointRow{\{\Theta\mathbin{\Vert} S_{4z}^{+}\}}{(0,-1,0)}{0}{0}{(0,0,-P_{1})}{(0,M_{1},0)}
}
\MOOJointClass{8}{d}{\(G_{d}=\bigl\{\)\(\{E\mathbin{\Vert} E\}\),\allowbreak{} \(\{C_{2\perp}\Theta\mathbin{\Vert} C_{2z}\}\)\(\bigr\}\)}{
  \MOOJointRow{\{E\mathbin{\Vert} E\}}{(n_{x},n_{y},0)}{A}{0}{(0,0,P_{1})}{(M_{2},M_{1},0)}
  \MOOJointRow{\{E\mathbin{\Vert} C_{2z}\}}{(-n_{x},-n_{y},0)}{A}{0}{(0,0,P_{1})}{(-M_{2},-M_{1},0)}
  \MOOJointRow{\{E\mathbin{\Vert} \sigma_{y}\}}{(-n_{x},n_{y},0)}{-A}{0}{(0,0,P_{1})}{(-M_{2},M_{1},0)}
  \MOOJointRow{\{E\mathbin{\Vert} \sigma_{x}\}}{(n_{x},-n_{y},0)}{-A}{0}{(0,0,P_{1})}{(M_{2},-M_{1},0)}
  \MOOJointRow{\{\Theta\mathbin{\Vert} S_{4z}^{-}\}}{(-n_{y},n_{x},0)}{-A}{0}{(0,0,-P_{1})}{(M_{1},-M_{2},0)}
  \MOOJointRow{\{\Theta\mathbin{\Vert} S_{4z}^{+}\}}{(n_{y},-n_{x},0)}{-A}{0}{(0,0,-P_{1})}{(-M_{1},M_{2},0)}
  \MOOJointRow{\{\Theta\mathbin{\Vert} C_{2b}\}}{(-n_{y},-n_{x},0)}{A}{0}{(0,0,-P_{1})}{(M_{1},M_{2},0)}
  \MOOJointRow{\{\Theta\mathbin{\Vert} C_{2a}\}}{(n_{y},n_{x},0)}{A}{0}{(0,0,-P_{1})}{(-M_{1},-M_{2},0)}
}
\MOOJointClass{8}{e}{\(G_{e}=\bigl\{\)\(\{E\mathbin{\Vert} E\}\),\allowbreak{} \(\{C_{2\perp}\mathbin{\Vert} C_{2b}\}\)\(\bigr\}\)}{
  \MOOJointRow{\{E\mathbin{\Vert} E\}}{(n_{x},n_{x},n_{z})}{A}{B}{(-P_{1},P_{1},0)}{(-M_{1},M_{1},0)}
  \MOOJointRow{\{E\mathbin{\Vert} C_{2z}\}}{(-n_{x},-n_{x},n_{z})}{A}{B}{(P_{1},-P_{1},0)}{(M_{1},-M_{1},0)}
  \MOOJointRow{\{E\mathbin{\Vert} \sigma_{y}\}}{(-n_{x},n_{x},-n_{z})}{-A}{-B}{(-P_{1},-P_{1},0)}{(M_{1},M_{1},0)}
  \MOOJointRow{\{E\mathbin{\Vert} \sigma_{x}\}}{(n_{x},-n_{x},-n_{z})}{-A}{-B}{(P_{1},P_{1},0)}{(-M_{1},-M_{1},0)}
  \MOOJointRow{\{\Theta\mathbin{\Vert} S_{4z}^{-}\}}{(-n_{x},n_{x},n_{z})}{-A}{B}{(P_{1},P_{1},0)}{(M_{1},M_{1},0)}
  \MOOJointRow{\{\Theta\mathbin{\Vert} S_{4z}^{+}\}}{(n_{x},-n_{x},n_{z})}{-A}{B}{(-P_{1},-P_{1},0)}{(-M_{1},-M_{1},0)}
  \MOOJointRow{\{\Theta\mathbin{\Vert} C_{2b}\}}{(-n_{x},-n_{x},-n_{z})}{A}{-B}{(-P_{1},P_{1},0)}{(M_{1},-M_{1},0)}
  \MOOJointRow{\{\Theta\mathbin{\Vert} C_{2a}\}}{(n_{x},n_{x},-n_{z})}{A}{-B}{(P_{1},-P_{1},0)}{(-M_{1},M_{1},0)}
}
\MOOJointClass{8}{f}{\(G_{f}=\bigl\{\)\(\{E\mathbin{\Vert} E\}\),\allowbreak{} \(\{C_{2\perp}\Theta\mathbin{\Vert} \sigma_{x}\}\)\(\bigr\}\)}{
  \MOOJointRow{\{E\mathbin{\Vert} E\}}{(0,n_{y},n_{z})}{0}{B}{(0,P_{2},P_{1})}{(0,M_{2},M_{1})}
  \MOOJointRow{\{E\mathbin{\Vert} C_{2z}\}}{(0,-n_{y},n_{z})}{0}{B}{(0,-P_{2},P_{1})}{(0,-M_{2},M_{1})}
  \MOOJointRow{\{E\mathbin{\Vert} \sigma_{y}\}}{(0,n_{y},-n_{z})}{0}{-B}{(0,-P_{2},P_{1})}{(0,M_{2},-M_{1})}
  \MOOJointRow{\{E\mathbin{\Vert} \sigma_{x}\}}{(0,-n_{y},-n_{z})}{0}{-B}{(0,P_{2},P_{1})}{(0,-M_{2},-M_{1})}
  \MOOJointRow{\{\Theta\mathbin{\Vert} S_{4z}^{-}\}}{(-n_{y},0,n_{z})}{0}{B}{(P_{2},0,-P_{1})}{(M_{2},0,-M_{1})}
  \MOOJointRow{\{\Theta\mathbin{\Vert} S_{4z}^{+}\}}{(n_{y},0,n_{z})}{0}{B}{(-P_{2},0,-P_{1})}{(-M_{2},0,-M_{1})}
  \MOOJointRow{\{\Theta\mathbin{\Vert} C_{2b}\}}{(-n_{y},0,-n_{z})}{0}{-B}{(-P_{2},0,-P_{1})}{(M_{2},0,M_{1})}
  \MOOJointRow{\{\Theta\mathbin{\Vert} C_{2a}\}}{(n_{y},0,-n_{z})}{0}{-B}{(P_{2},0,-P_{1})}{(-M_{2},0,M_{1})}
}
\MOOJointClass{16}{g}{\(G_{g}=\bigl\{\)\(\{E\mathbin{\Vert} E\}\)\(\bigr\}\)}{
  \MOOJointRow{\{E\mathbin{\Vert} E\}}{(n_{x},n_{y},n_{z})}{A}{B}{(P_{3},P_{2},P_{1})}{(M_{3},M_{2},M_{1})}
  \MOOJointRow{\{E\mathbin{\Vert} C_{2z}\}}{(-n_{x},-n_{y},n_{z})}{A}{B}{(-P_{3},-P_{2},P_{1})}{(-M_{3},-M_{2},M_{1})}
  \MOOJointRow{\{E\mathbin{\Vert} \sigma_{y}\}}{(-n_{x},n_{y},-n_{z})}{-A}{-B}{(P_{3},-P_{2},P_{1})}{(-M_{3},M_{2},-M_{1})}
  \MOOJointRow{\{E\mathbin{\Vert} \sigma_{x}\}}{(n_{x},-n_{y},-n_{z})}{-A}{-B}{(-P_{3},P_{2},P_{1})}{(M_{3},-M_{2},-M_{1})}
  \MOOJointRow{\{\Theta\mathbin{\Vert} S_{4z}^{-}\}}{(-n_{y},n_{x},n_{z})}{-A}{B}{(P_{2},-P_{3},-P_{1})}{(M_{2},-M_{3},-M_{1})}
  \MOOJointRow{\{\Theta\mathbin{\Vert} S_{4z}^{+}\}}{(n_{y},-n_{x},n_{z})}{-A}{B}{(-P_{2},P_{3},-P_{1})}{(-M_{2},M_{3},-M_{1})}
  \MOOJointRow{\{\Theta\mathbin{\Vert} C_{2b}\}}{(-n_{y},-n_{x},-n_{z})}{A}{-B}{(-P_{2},-P_{3},-P_{1})}{(M_{2},M_{3},M_{1})}
  \MOOJointRow{\{\Theta\mathbin{\Vert} C_{2a}\}}{(n_{y},n_{x},-n_{z})}{A}{-B}{(P_{2},P_{3},-P_{1})}{(-M_{2},-M_{3},M_{1})}
  \MOOJointRow{\{C_{2\perp}\Theta\mathbin{\Vert} E\}}{(-n_{x},-n_{y},-n_{z})}{A}{-B}{(P_{3},P_{2},P_{1})}{(-M_{3},-M_{2},-M_{1})}
  \MOOJointRow{\{C_{2\perp}\Theta\mathbin{\Vert} C_{2z}\}}{(n_{x},n_{y},-n_{z})}{A}{-B}{(-P_{3},-P_{2},P_{1})}{(M_{3},M_{2},-M_{1})}
  \MOOJointRow{\{C_{2\perp}\Theta\mathbin{\Vert} \sigma_{y}\}}{(n_{x},-n_{y},n_{z})}{-A}{B}{(P_{3},-P_{2},P_{1})}{(M_{3},-M_{2},M_{1})}
  \MOOJointRow{\{C_{2\perp}\Theta\mathbin{\Vert} \sigma_{x}\}}{(-n_{x},n_{y},n_{z})}{-A}{B}{(-P_{3},P_{2},P_{1})}{(-M_{3},M_{2},M_{1})}
  \MOOJointRow{\{C_{2\perp}\mathbin{\Vert} S_{4z}^{-}\}}{(n_{y},-n_{x},-n_{z})}{-A}{-B}{(P_{2},-P_{3},-P_{1})}{(-M_{2},M_{3},M_{1})}
  \MOOJointRow{\{C_{2\perp}\mathbin{\Vert} S_{4z}^{+}\}}{(-n_{y},n_{x},-n_{z})}{-A}{-B}{(-P_{2},P_{3},-P_{1})}{(M_{2},-M_{3},M_{1})}
  \MOOJointRow{\{C_{2\perp}\mathbin{\Vert} C_{2b}\}}{(n_{y},n_{x},n_{z})}{A}{B}{(-P_{2},-P_{3},-P_{1})}{(-M_{2},-M_{3},-M_{1})}
  \MOOJointRow{\{C_{2\perp}\mathbin{\Vert} C_{2a}\}}{(-n_{y},-n_{x},n_{z})}{A}{B}{(P_{2},P_{3},-P_{1})}{(M_{2},M_{3},-M_{1})}
}
\MOOJointEndTable

\MOOJointTable{Wyckoff MOOs and tensorial forms for \mbox{\texttt{115.1.2.3.L}}, \mbox{\texttt{116.1.2.3.L}}, \mbox{\texttt{117.1.2.3.L}}, \mbox{\texttt{118.1.2.3.L}}, \mbox{\texttt{119.1.2.3.L}}, \mbox{\texttt{120.1.2.3.L}}}{tab:magnetic-orientation-070,tab:moo-responses-070}
\MOOJointClass{2}{a}{\(G_{a}=\bigl\{\)\(\{E\mathbin{\Vert} E\}\),\allowbreak{} \(\{E\mathbin{\Vert} C_{2z}\}\),\allowbreak{} \(\{\Theta\mathbin{\Vert} S_{4z}^{-}\}\),\allowbreak{} \(\{\Theta\mathbin{\Vert} S_{4z}^{+}\}\),\allowbreak{} \(\{C_{2\perp}\Theta\mathbin{\Vert} C_{2a}\}\),\allowbreak{} \(\{C_{2\perp}\Theta\mathbin{\Vert} C_{2b}\}\),\allowbreak{} \(\{C_{2\perp}\mathbin{\Vert} \sigma_{y}\}\),\allowbreak{} \(\{C_{2\perp}\mathbin{\Vert} \sigma_{x}\}\)\(\bigr\}\)}{
  \MOOJointRow{\{E\mathbin{\Vert} E\}}{(0,0,1)}{0}{0}{(0,0,0)}{(0,0,0)}
  \MOOJointRow{\{E\mathbin{\Vert} C_{2a}\}}{(0,0,-1)}{0}{0}{(0,0,0)}{(0,0,0)}
}
\MOOJointClass{4}{b}{\(G_{b}=\bigl\{\)\(\{E\mathbin{\Vert} E\}\),\allowbreak{} \(\{E\mathbin{\Vert} C_{2a}\}\),\allowbreak{} \(\{C_{2\perp}\Theta\mathbin{\Vert} C_{2z}\}\),\allowbreak{} \(\{C_{2\perp}\Theta\mathbin{\Vert} C_{2b}\}\)\(\bigr\}\)}{
  \MOOJointRow{\{E\mathbin{\Vert} E\}}{(1,1,0)}{A}{0}{(0,0,0)}{(M_{1},M_{1},0)}
  \MOOJointRow{\{E\mathbin{\Vert} C_{2z}\}}{(-1,-1,0)}{A}{0}{(0,0,0)}{(-M_{1},-M_{1},0)}
  \MOOJointRow{\{\Theta\mathbin{\Vert} S_{4z}^{-}\}}{(-1,1,0)}{-A}{0}{(0,0,0)}{(M_{1},-M_{1},0)}
  \MOOJointRow{\{\Theta\mathbin{\Vert} S_{4z}^{+}\}}{(1,-1,0)}{-A}{0}{(0,0,0)}{(-M_{1},M_{1},0)}
}
\MOOJointClass{4}{c}{\(G_{c}=\bigl\{\)\(\{E\mathbin{\Vert} E\}\),\allowbreak{} \(\{\Theta\mathbin{\Vert} \sigma_{y}\}\),\allowbreak{} \(\{C_{2\perp}\Theta\mathbin{\Vert} C_{2z}\}\),\allowbreak{} \(\{C_{2\perp}\mathbin{\Vert} \sigma_{x}\}\)\(\bigr\}\)}{
  \MOOJointRow{\{E\mathbin{\Vert} E\}}{(0,1,0)}{0}{0}{(0,0,P_{1})}{(M_{1},0,0)}
  \MOOJointRow{\{E\mathbin{\Vert} C_{2z}\}}{(0,-1,0)}{0}{0}{(0,0,P_{1})}{(-M_{1},0,0)}
  \MOOJointRow{\{E\mathbin{\Vert} C_{2a}\}}{(1,0,0)}{0}{0}{(0,0,-P_{1})}{(0,M_{1},0)}
  \MOOJointRow{\{E\mathbin{\Vert} C_{2b}\}}{(-1,0,0)}{0}{0}{(0,0,-P_{1})}{(0,-M_{1},0)}
}
\MOOJointClass{8}{d}{\(G_{d}=\bigl\{\)\(\{E\mathbin{\Vert} E\}\),\allowbreak{} \(\{C_{2\perp}\Theta\mathbin{\Vert} C_{2z}\}\)\(\bigr\}\)}{
  \MOOJointRow{\{E\mathbin{\Vert} E\}}{(n_{x},n_{y},0)}{A}{0}{(0,0,P_{1})}{(M_{2},M_{1},0)}
  \MOOJointRow{\{E\mathbin{\Vert} C_{2z}\}}{(-n_{x},-n_{y},0)}{A}{0}{(0,0,P_{1})}{(-M_{2},-M_{1},0)}
  \MOOJointRow{\{E\mathbin{\Vert} C_{2a}\}}{(n_{y},n_{x},0)}{A}{0}{(0,0,-P_{1})}{(M_{1},M_{2},0)}
  \MOOJointRow{\{E\mathbin{\Vert} C_{2b}\}}{(-n_{y},-n_{x},0)}{A}{0}{(0,0,-P_{1})}{(-M_{1},-M_{2},0)}
  \MOOJointRow{\{\Theta\mathbin{\Vert} S_{4z}^{-}\}}{(-n_{y},n_{x},0)}{-A}{0}{(0,0,-P_{1})}{(M_{1},-M_{2},0)}
  \MOOJointRow{\{\Theta\mathbin{\Vert} S_{4z}^{+}\}}{(n_{y},-n_{x},0)}{-A}{0}{(0,0,-P_{1})}{(-M_{1},M_{2},0)}
  \MOOJointRow{\{\Theta\mathbin{\Vert} \sigma_{y}\}}{(-n_{x},n_{y},0)}{-A}{0}{(0,0,P_{1})}{(M_{2},-M_{1},0)}
  \MOOJointRow{\{\Theta\mathbin{\Vert} \sigma_{x}\}}{(n_{x},-n_{y},0)}{-A}{0}{(0,0,P_{1})}{(-M_{2},M_{1},0)}
}
\MOOJointClass{8}{e}{\(G_{e}=\bigl\{\)\(\{E\mathbin{\Vert} E\}\),\allowbreak{} \(\{C_{2\perp}\Theta\mathbin{\Vert} C_{2a}\}\)\(\bigr\}\)}{
  \MOOJointRow{\{E\mathbin{\Vert} E\}}{(n_{x},-n_{x},n_{z})}{A}{0}{(P_{1},P_{1},0)}{(-M_{2},M_{2},M_{1})}
  \MOOJointRow{\{E\mathbin{\Vert} C_{2z}\}}{(-n_{x},n_{x},n_{z})}{A}{0}{(-P_{1},-P_{1},0)}{(M_{2},-M_{2},M_{1})}
  \MOOJointRow{\{E\mathbin{\Vert} C_{2a}\}}{(-n_{x},n_{x},-n_{z})}{A}{0}{(P_{1},P_{1},0)}{(M_{2},-M_{2},-M_{1})}
  \MOOJointRow{\{E\mathbin{\Vert} C_{2b}\}}{(n_{x},-n_{x},-n_{z})}{A}{0}{(-P_{1},-P_{1},0)}{(-M_{2},M_{2},-M_{1})}
  \MOOJointRow{\{\Theta\mathbin{\Vert} S_{4z}^{-}\}}{(n_{x},n_{x},n_{z})}{-A}{0}{(P_{1},-P_{1},0)}{(M_{2},M_{2},-M_{1})}
  \MOOJointRow{\{\Theta\mathbin{\Vert} S_{4z}^{+}\}}{(-n_{x},-n_{x},n_{z})}{-A}{0}{(-P_{1},P_{1},0)}{(-M_{2},-M_{2},-M_{1})}
  \MOOJointRow{\{\Theta\mathbin{\Vert} \sigma_{y}\}}{(-n_{x},-n_{x},-n_{z})}{-A}{0}{(P_{1},-P_{1},0)}{(-M_{2},-M_{2},M_{1})}
  \MOOJointRow{\{\Theta\mathbin{\Vert} \sigma_{x}\}}{(n_{x},n_{x},-n_{z})}{-A}{0}{(-P_{1},P_{1},0)}{(M_{2},M_{2},M_{1})}
}
\MOOJointClass{8}{f}{\(G_{f}=\bigl\{\)\(\{E\mathbin{\Vert} E\}\),\allowbreak{} \(\{C_{2\perp}\mathbin{\Vert} \sigma_{y}\}\)\(\bigr\}\)}{
  \MOOJointRow{\{E\mathbin{\Vert} E\}}{(n_{x},0,n_{z})}{0}{0}{(P_{2},0,P_{1})}{(0,M_{1},0)}
  \MOOJointRow{\{E\mathbin{\Vert} C_{2z}\}}{(-n_{x},0,n_{z})}{0}{0}{(-P_{2},0,P_{1})}{(0,-M_{1},0)}
  \MOOJointRow{\{E\mathbin{\Vert} C_{2a}\}}{(0,n_{x},-n_{z})}{0}{0}{(0,P_{2},-P_{1})}{(M_{1},0,0)}
  \MOOJointRow{\{E\mathbin{\Vert} C_{2b}\}}{(0,-n_{x},-n_{z})}{0}{0}{(0,-P_{2},-P_{1})}{(-M_{1},0,0)}
  \MOOJointRow{\{\Theta\mathbin{\Vert} S_{4z}^{-}\}}{(0,n_{x},n_{z})}{0}{0}{(0,-P_{2},-P_{1})}{(M_{1},0,0)}
  \MOOJointRow{\{\Theta\mathbin{\Vert} S_{4z}^{+}\}}{(0,-n_{x},n_{z})}{0}{0}{(0,P_{2},-P_{1})}{(-M_{1},0,0)}
  \MOOJointRow{\{\Theta\mathbin{\Vert} \sigma_{y}\}}{(-n_{x},0,-n_{z})}{0}{0}{(P_{2},0,P_{1})}{(0,-M_{1},0)}
  \MOOJointRow{\{\Theta\mathbin{\Vert} \sigma_{x}\}}{(n_{x},0,-n_{z})}{0}{0}{(-P_{2},0,P_{1})}{(0,M_{1},0)}
}
\MOOJointClass{16}{g}{\(G_{g}=\bigl\{\)\(\{E\mathbin{\Vert} E\}\)\(\bigr\}\)}{
  \MOOJointRow{\{E\mathbin{\Vert} E\}}{(n_{x},n_{y},n_{z})}{A}{B}{(P_{3},P_{2},P_{1})}{(M_{3},M_{2},M_{1})}
  \MOOJointRow{\{E\mathbin{\Vert} C_{2z}\}}{(-n_{x},-n_{y},n_{z})}{A}{B}{(-P_{3},-P_{2},P_{1})}{(-M_{3},-M_{2},M_{1})}
  \MOOJointRow{\{E\mathbin{\Vert} C_{2a}\}}{(n_{y},n_{x},-n_{z})}{A}{B}{(P_{2},P_{3},-P_{1})}{(M_{2},M_{3},-M_{1})}
  \MOOJointRow{\{E\mathbin{\Vert} C_{2b}\}}{(-n_{y},-n_{x},-n_{z})}{A}{B}{(-P_{2},-P_{3},-P_{1})}{(-M_{2},-M_{3},-M_{1})}
  \MOOJointRow{\{\Theta\mathbin{\Vert} S_{4z}^{-}\}}{(-n_{y},n_{x},n_{z})}{-A}{B}{(P_{2},-P_{3},-P_{1})}{(M_{2},-M_{3},-M_{1})}
  \MOOJointRow{\{\Theta\mathbin{\Vert} S_{4z}^{+}\}}{(n_{y},-n_{x},n_{z})}{-A}{B}{(-P_{2},P_{3},-P_{1})}{(-M_{2},M_{3},-M_{1})}
  \MOOJointRow{\{\Theta\mathbin{\Vert} \sigma_{y}\}}{(-n_{x},n_{y},-n_{z})}{-A}{B}{(P_{3},-P_{2},P_{1})}{(M_{3},-M_{2},M_{1})}
  \MOOJointRow{\{\Theta\mathbin{\Vert} \sigma_{x}\}}{(n_{x},-n_{y},-n_{z})}{-A}{B}{(-P_{3},P_{2},P_{1})}{(-M_{3},M_{2},M_{1})}
  \MOOJointRow{\{C_{2\perp}\Theta\mathbin{\Vert} E\}}{(-n_{x},-n_{y},-n_{z})}{A}{-B}{(P_{3},P_{2},P_{1})}{(-M_{3},-M_{2},-M_{1})}
  \MOOJointRow{\{C_{2\perp}\Theta\mathbin{\Vert} C_{2z}\}}{(n_{x},n_{y},-n_{z})}{A}{-B}{(-P_{3},-P_{2},P_{1})}{(M_{3},M_{2},-M_{1})}
  \MOOJointRow{\{C_{2\perp}\Theta\mathbin{\Vert} C_{2a}\}}{(-n_{y},-n_{x},n_{z})}{A}{-B}{(P_{2},P_{3},-P_{1})}{(-M_{2},-M_{3},M_{1})}
  \MOOJointRow{\{C_{2\perp}\Theta\mathbin{\Vert} C_{2b}\}}{(n_{y},n_{x},n_{z})}{A}{-B}{(-P_{2},-P_{3},-P_{1})}{(M_{2},M_{3},M_{1})}
  \MOOJointRow{\{C_{2\perp}\mathbin{\Vert} S_{4z}^{-}\}}{(n_{y},-n_{x},-n_{z})}{-A}{-B}{(P_{2},-P_{3},-P_{1})}{(-M_{2},M_{3},M_{1})}
  \MOOJointRow{\{C_{2\perp}\mathbin{\Vert} S_{4z}^{+}\}}{(-n_{y},n_{x},-n_{z})}{-A}{-B}{(-P_{2},P_{3},-P_{1})}{(M_{2},-M_{3},M_{1})}
  \MOOJointRow{\{C_{2\perp}\mathbin{\Vert} \sigma_{y}\}}{(n_{x},-n_{y},n_{z})}{-A}{-B}{(P_{3},-P_{2},P_{1})}{(-M_{3},M_{2},-M_{1})}
  \MOOJointRow{\{C_{2\perp}\mathbin{\Vert} \sigma_{x}\}}{(-n_{x},n_{y},n_{z})}{-A}{-B}{(-P_{3},P_{2},P_{1})}{(M_{3},-M_{2},-M_{1})}
}
\MOOJointEndTable

\MOOJointTable{Wyckoff MOOs and tensorial forms for \mbox{\texttt{115.2.1.1.L}}, \mbox{\texttt{115.2.1.2.L}}, \mbox{\texttt{115.2.1.3.L}}, \mbox{\texttt{115.2.1.4.L}}, \mbox{\texttt{115.2.1.5.L}}, \mbox{\texttt{116.2.1.1.L}}, \mbox{\texttt{116.2.1.2.L}}, \mbox{\texttt{117.2.1.1.L}}, \mbox{\texttt{117.2.1.2.L}}, \mbox{\texttt{118.2.1.1.L}}, \mbox{\texttt{119.2.1.1.L}}, \mbox{\texttt{119.2.1.2.L}}, \mbox{\texttt{120.2.1.1.L}}, \mbox{\texttt{120.2.1.2.L}}}{tab:magnetic-orientation-071,tab:moo-responses-071}
\MOOJointClass{2}{a}{\(G_{a}=\bigl\{\)\(\{E\mathbin{\Vert} E\}\),\allowbreak{} \(\{E\mathbin{\Vert} C_{2z}\}\),\allowbreak{} \(\{E\mathbin{\Vert} S_{4z}^{-}\}\),\allowbreak{} \(\{E\mathbin{\Vert} S_{4z}^{+}\}\),\allowbreak{} \(\{\Theta\mathbin{\Vert} E\}\),\allowbreak{} \(\{\Theta\mathbin{\Vert} C_{2z}\}\),\allowbreak{} \(\{\Theta\mathbin{\Vert} S_{4z}^{-}\}\),\allowbreak{} \(\{\Theta\mathbin{\Vert} S_{4z}^{+}\}\),\allowbreak{} \(\{C_{2\perp}\Theta\mathbin{\Vert} \sigma_{y}\}\),\allowbreak{} \(\{C_{2\perp}\Theta\mathbin{\Vert} \sigma_{x}\}\),\allowbreak{} \(\{C_{2\perp}\Theta\mathbin{\Vert} C_{2a}\}\),\allowbreak{} \(\{C_{2\perp}\Theta\mathbin{\Vert} C_{2b}\}\),\allowbreak{} \(\{C_{2\perp}\mathbin{\Vert} \sigma_{y}\}\),\allowbreak{} \(\{C_{2\perp}\mathbin{\Vert} \sigma_{x}\}\),\allowbreak{} \(\{C_{2\perp}\mathbin{\Vert} C_{2a}\}\),\allowbreak{} \(\{C_{2\perp}\mathbin{\Vert} C_{2b}\}\)\(\bigr\}\)}{
  \MOOJointRow{\{E\mathbin{\Vert} E\}}{(0,0,1)}{0}{0}{(0,0,0)}{(0,0,0)}
  \MOOJointRow{\{E\mathbin{\Vert} \sigma_{y}\}}{(0,0,-1)}{0}{0}{(0,0,0)}{(0,0,0)}
}
\MOOJointClass{4}{b}{\(G_{b}=\bigl\{\)\(\{E\mathbin{\Vert} E\}\),\allowbreak{} \(\{E\mathbin{\Vert} C_{2a}\}\),\allowbreak{} \(\{\Theta\mathbin{\Vert} E\}\),\allowbreak{} \(\{\Theta\mathbin{\Vert} C_{2a}\}\),\allowbreak{} \(\{C_{2\perp}\Theta\mathbin{\Vert} C_{2z}\}\),\allowbreak{} \(\{C_{2\perp}\Theta\mathbin{\Vert} C_{2b}\}\),\allowbreak{} \(\{C_{2\perp}\mathbin{\Vert} C_{2z}\}\),\allowbreak{} \(\{C_{2\perp}\mathbin{\Vert} C_{2b}\}\)\(\bigr\}\)}{
  \MOOJointRow{\{E\mathbin{\Vert} E\}}{(1,1,0)}{A}{0}{(0,0,0)}{(0,0,0)}
  \MOOJointRow{\{E\mathbin{\Vert} C_{2z}\}}{(-1,-1,0)}{A}{0}{(0,0,0)}{(0,0,0)}
  \MOOJointRow{\{E\mathbin{\Vert} S_{4z}^{-}\}}{(-1,1,0)}{-A}{0}{(0,0,0)}{(0,0,0)}
  \MOOJointRow{\{E\mathbin{\Vert} S_{4z}^{+}\}}{(1,-1,0)}{-A}{0}{(0,0,0)}{(0,0,0)}
}
\MOOJointClass{4}{c}{\(G_{c}=\bigl\{\)\(\{E\mathbin{\Vert} E\}\),\allowbreak{} \(\{E\mathbin{\Vert} \sigma_{y}\}\),\allowbreak{} \(\{\Theta\mathbin{\Vert} E\}\),\allowbreak{} \(\{\Theta\mathbin{\Vert} \sigma_{y}\}\),\allowbreak{} \(\{C_{2\perp}\Theta\mathbin{\Vert} C_{2z}\}\),\allowbreak{} \(\{C_{2\perp}\Theta\mathbin{\Vert} \sigma_{x}\}\),\allowbreak{} \(\{C_{2\perp}\mathbin{\Vert} C_{2z}\}\),\allowbreak{} \(\{C_{2\perp}\mathbin{\Vert} \sigma_{x}\}\)\(\bigr\}\)}{
  \MOOJointRow{\{E\mathbin{\Vert} E\}}{(0,1,0)}{0}{0}{(0,0,P_{1})}{(0,0,0)}
  \MOOJointRow{\{E\mathbin{\Vert} C_{2z}\}}{(0,-1,0)}{0}{0}{(0,0,P_{1})}{(0,0,0)}
  \MOOJointRow{\{E\mathbin{\Vert} S_{4z}^{-}\}}{(-1,0,0)}{0}{0}{(0,0,-P_{1})}{(0,0,0)}
  \MOOJointRow{\{E\mathbin{\Vert} S_{4z}^{+}\}}{(1,0,0)}{0}{0}{(0,0,-P_{1})}{(0,0,0)}
}
\MOOJointClass{8}{d}{\(G_{d}=\bigl\{\)\(\{E\mathbin{\Vert} E\}\),\allowbreak{} \(\{\Theta\mathbin{\Vert} E\}\),\allowbreak{} \(\{C_{2\perp}\Theta\mathbin{\Vert} C_{2z}\}\),\allowbreak{} \(\{C_{2\perp}\mathbin{\Vert} C_{2z}\}\)\(\bigr\}\)}{
  \MOOJointRow{\{E\mathbin{\Vert} E\}}{(n_{x},n_{y},0)}{A}{0}{(0,0,P_{1})}{(0,0,0)}
  \MOOJointRow{\{E\mathbin{\Vert} C_{2z}\}}{(-n_{x},-n_{y},0)}{A}{0}{(0,0,P_{1})}{(0,0,0)}
  \MOOJointRow{\{E\mathbin{\Vert} S_{4z}^{-}\}}{(-n_{y},n_{x},0)}{-A}{0}{(0,0,-P_{1})}{(0,0,0)}
  \MOOJointRow{\{E\mathbin{\Vert} S_{4z}^{+}\}}{(n_{y},-n_{x},0)}{-A}{0}{(0,0,-P_{1})}{(0,0,0)}
  \MOOJointRow{\{E\mathbin{\Vert} \sigma_{y}\}}{(-n_{x},n_{y},0)}{-A}{0}{(0,0,P_{1})}{(0,0,0)}
  \MOOJointRow{\{E\mathbin{\Vert} \sigma_{x}\}}{(n_{x},-n_{y},0)}{-A}{0}{(0,0,P_{1})}{(0,0,0)}
  \MOOJointRow{\{E\mathbin{\Vert} C_{2a}\}}{(n_{y},n_{x},0)}{A}{0}{(0,0,-P_{1})}{(0,0,0)}
  \MOOJointRow{\{E\mathbin{\Vert} C_{2b}\}}{(-n_{y},-n_{x},0)}{A}{0}{(0,0,-P_{1})}{(0,0,0)}
}
\MOOJointClass{8}{e}{\(G_{e}=\bigl\{\)\(\{E\mathbin{\Vert} E\}\),\allowbreak{} \(\{\Theta\mathbin{\Vert} E\}\),\allowbreak{} \(\{C_{2\perp}\Theta\mathbin{\Vert} C_{2a}\}\),\allowbreak{} \(\{C_{2\perp}\mathbin{\Vert} C_{2a}\}\)\(\bigr\}\)}{
  \MOOJointRow{\{E\mathbin{\Vert} E\}}{(n_{x},-n_{x},n_{z})}{A}{0}{(P_{1},P_{1},0)}{(0,0,0)}
  \MOOJointRow{\{E\mathbin{\Vert} C_{2z}\}}{(-n_{x},n_{x},n_{z})}{A}{0}{(-P_{1},-P_{1},0)}{(0,0,0)}
  \MOOJointRow{\{E\mathbin{\Vert} S_{4z}^{-}\}}{(n_{x},n_{x},n_{z})}{-A}{0}{(P_{1},-P_{1},0)}{(0,0,0)}
  \MOOJointRow{\{E\mathbin{\Vert} S_{4z}^{+}\}}{(-n_{x},-n_{x},n_{z})}{-A}{0}{(-P_{1},P_{1},0)}{(0,0,0)}
  \MOOJointRow{\{E\mathbin{\Vert} \sigma_{y}\}}{(-n_{x},-n_{x},-n_{z})}{-A}{0}{(P_{1},-P_{1},0)}{(0,0,0)}
  \MOOJointRow{\{E\mathbin{\Vert} \sigma_{x}\}}{(n_{x},n_{x},-n_{z})}{-A}{0}{(-P_{1},P_{1},0)}{(0,0,0)}
  \MOOJointRow{\{E\mathbin{\Vert} C_{2a}\}}{(-n_{x},n_{x},-n_{z})}{A}{0}{(P_{1},P_{1},0)}{(0,0,0)}
  \MOOJointRow{\{E\mathbin{\Vert} C_{2b}\}}{(n_{x},-n_{x},-n_{z})}{A}{0}{(-P_{1},-P_{1},0)}{(0,0,0)}
}
\MOOJointClass{8}{f}{\(G_{f}=\bigl\{\)\(\{E\mathbin{\Vert} E\}\),\allowbreak{} \(\{\Theta\mathbin{\Vert} E\}\),\allowbreak{} \(\{C_{2\perp}\Theta\mathbin{\Vert} \sigma_{y}\}\),\allowbreak{} \(\{C_{2\perp}\mathbin{\Vert} \sigma_{y}\}\)\(\bigr\}\)}{
  \MOOJointRow{\{E\mathbin{\Vert} E\}}{(n_{x},0,n_{z})}{0}{0}{(P_{2},0,P_{1})}{(0,0,0)}
  \MOOJointRow{\{E\mathbin{\Vert} C_{2z}\}}{(-n_{x},0,n_{z})}{0}{0}{(-P_{2},0,P_{1})}{(0,0,0)}
  \MOOJointRow{\{E\mathbin{\Vert} S_{4z}^{-}\}}{(0,n_{x},n_{z})}{0}{0}{(0,-P_{2},-P_{1})}{(0,0,0)}
  \MOOJointRow{\{E\mathbin{\Vert} S_{4z}^{+}\}}{(0,-n_{x},n_{z})}{0}{0}{(0,P_{2},-P_{1})}{(0,0,0)}
  \MOOJointRow{\{E\mathbin{\Vert} \sigma_{y}\}}{(-n_{x},0,-n_{z})}{0}{0}{(P_{2},0,P_{1})}{(0,0,0)}
  \MOOJointRow{\{E\mathbin{\Vert} \sigma_{x}\}}{(n_{x},0,-n_{z})}{0}{0}{(-P_{2},0,P_{1})}{(0,0,0)}
  \MOOJointRow{\{E\mathbin{\Vert} C_{2a}\}}{(0,n_{x},-n_{z})}{0}{0}{(0,P_{2},-P_{1})}{(0,0,0)}
  \MOOJointRow{\{E\mathbin{\Vert} C_{2b}\}}{(0,-n_{x},-n_{z})}{0}{0}{(0,-P_{2},-P_{1})}{(0,0,0)}
}
\MOOJointClass{16}{g}{\(G_{g}=\bigl\{\)\(\{E\mathbin{\Vert} E\}\),\allowbreak{} \(\{\Theta\mathbin{\Vert} E\}\)\(\bigr\}\)}{
  \MOOJointRow{\{E\mathbin{\Vert} E\}}{(n_{x},n_{y},n_{z})}{A}{0}{(P_{3},P_{2},P_{1})}{(0,0,0)}
  \MOOJointRow{\{E\mathbin{\Vert} C_{2z}\}}{(-n_{x},-n_{y},n_{z})}{A}{0}{(-P_{3},-P_{2},P_{1})}{(0,0,0)}
  \MOOJointRow{\{E\mathbin{\Vert} S_{4z}^{-}\}}{(-n_{y},n_{x},n_{z})}{-A}{0}{(P_{2},-P_{3},-P_{1})}{(0,0,0)}
  \MOOJointRow{\{E\mathbin{\Vert} S_{4z}^{+}\}}{(n_{y},-n_{x},n_{z})}{-A}{0}{(-P_{2},P_{3},-P_{1})}{(0,0,0)}
  \MOOJointRow{\{E\mathbin{\Vert} \sigma_{y}\}}{(-n_{x},n_{y},-n_{z})}{-A}{0}{(P_{3},-P_{2},P_{1})}{(0,0,0)}
  \MOOJointRow{\{E\mathbin{\Vert} \sigma_{x}\}}{(n_{x},-n_{y},-n_{z})}{-A}{0}{(-P_{3},P_{2},P_{1})}{(0,0,0)}
  \MOOJointRow{\{E\mathbin{\Vert} C_{2a}\}}{(n_{y},n_{x},-n_{z})}{A}{0}{(P_{2},P_{3},-P_{1})}{(0,0,0)}
  \MOOJointRow{\{E\mathbin{\Vert} C_{2b}\}}{(-n_{y},-n_{x},-n_{z})}{A}{0}{(-P_{2},-P_{3},-P_{1})}{(0,0,0)}
  \MOOJointRow{\{C_{2\perp}\Theta\mathbin{\Vert} E\}}{(-n_{x},-n_{y},-n_{z})}{A}{0}{(P_{3},P_{2},P_{1})}{(0,0,0)}
  \MOOJointRow{\{C_{2\perp}\Theta\mathbin{\Vert} C_{2z}\}}{(n_{x},n_{y},-n_{z})}{A}{0}{(-P_{3},-P_{2},P_{1})}{(0,0,0)}
  \MOOJointRow{\{C_{2\perp}\Theta\mathbin{\Vert} S_{4z}^{-}\}}{(n_{y},-n_{x},-n_{z})}{-A}{0}{(P_{2},-P_{3},-P_{1})}{(0,0,0)}
  \MOOJointRow{\{C_{2\perp}\Theta\mathbin{\Vert} S_{4z}^{+}\}}{(-n_{y},n_{x},-n_{z})}{-A}{0}{(-P_{2},P_{3},-P_{1})}{(0,0,0)}
  \MOOJointRow{\{C_{2\perp}\Theta\mathbin{\Vert} \sigma_{y}\}}{(n_{x},-n_{y},n_{z})}{-A}{0}{(P_{3},-P_{2},P_{1})}{(0,0,0)}
  \MOOJointRow{\{C_{2\perp}\Theta\mathbin{\Vert} \sigma_{x}\}}{(-n_{x},n_{y},n_{z})}{-A}{0}{(-P_{3},P_{2},P_{1})}{(0,0,0)}
  \MOOJointRow{\{C_{2\perp}\Theta\mathbin{\Vert} C_{2a}\}}{(-n_{y},-n_{x},n_{z})}{A}{0}{(P_{2},P_{3},-P_{1})}{(0,0,0)}
  \MOOJointRow{\{C_{2\perp}\Theta\mathbin{\Vert} C_{2b}\}}{(n_{y},n_{x},n_{z})}{A}{0}{(-P_{2},-P_{3},-P_{1})}{(0,0,0)}
}
\MOOJointEndTable

\MOOJointTable{Wyckoff MOOs and tensorial forms for \mbox{\texttt{123.1.1.1.L}}, \mbox{\texttt{124.1.1.1.L}}, \mbox{\texttt{125.1.1.1.L}}, \mbox{\texttt{126.1.1.1.L}}, \mbox{\texttt{127.1.1.1.L}}, \mbox{\texttt{128.1.1.1.L}}, \mbox{\texttt{129.1.1.1.L}}, \mbox{\texttt{130.1.1.1.L}}, \mbox{\texttt{131.1.1.1.L}}, \mbox{\texttt{132.1.1.1.L}}, \mbox{\texttt{133.1.1.1.L}}, \mbox{\texttt{134.1.1.1.L}}, \mbox{\texttt{135.1.1.1.L}}, \mbox{\texttt{136.1.1.1.L}}, \mbox{\texttt{137.1.1.1.L}}, \mbox{\texttt{138.1.1.1.L}}, \mbox{\texttt{139.1.1.1.L}}, \mbox{\texttt{140.1.1.1.L}}, \mbox{\texttt{141.1.1.1.L}}, \mbox{\texttt{142.1.1.1.L}}}{tab:magnetic-orientation-072,tab:moo-responses-072}
\MOOJointClass{2}{a}{\(G_{a}=\bigl\{\)\(\{E\mathbin{\Vert} E\}\),\allowbreak{} \(\{E\mathbin{\Vert} C_{2z}\}\),\allowbreak{} \(\{E\mathbin{\Vert} C_{4z}^{+}\}\),\allowbreak{} \(\{E\mathbin{\Vert} C_{4z}^{-}\}\),\allowbreak{} \(\{E\mathbin{\Vert} I\}\),\allowbreak{} \(\{E\mathbin{\Vert} \sigma_{z}\}\),\allowbreak{} \(\{E\mathbin{\Vert} S_{4z}^{-}\}\),\allowbreak{} \(\{E\mathbin{\Vert} S_{4z}^{+}\}\),\allowbreak{} \(\{C_{2\perp}\Theta\mathbin{\Vert} C_{2y}\}\),\allowbreak{} \(\{C_{2\perp}\Theta\mathbin{\Vert} C_{2x}\}\),\allowbreak{} \(\{C_{2\perp}\Theta\mathbin{\Vert} C_{2a}\}\),\allowbreak{} \(\{C_{2\perp}\Theta\mathbin{\Vert} C_{2b}\}\),\allowbreak{} \(\{C_{2\perp}\Theta\mathbin{\Vert} \sigma_{y}\}\),\allowbreak{} \(\{C_{2\perp}\Theta\mathbin{\Vert} \sigma_{x}\}\),\allowbreak{} \(\{C_{2\perp}\Theta\mathbin{\Vert} \sigma_{da}\}\),\allowbreak{} \(\{C_{2\perp}\Theta\mathbin{\Vert} \sigma_{db}\}\)\(\bigr\}\)}{
  \MOOJointRow{\{E\mathbin{\Vert} E\}}{(0,0,1)}{0}{0}{(0,0,0)}{(0,0,M_{1})}
  \MOOJointRow{\{E\mathbin{\Vert} C_{2y}\}}{(0,0,-1)}{0}{0}{(0,0,0)}{(0,0,-M_{1})}
}
\MOOJointClass{4}{b}{\(G_{b}=\bigl\{\)\(\{E\mathbin{\Vert} E\}\),\allowbreak{} \(\{E\mathbin{\Vert} C_{2y}\}\),\allowbreak{} \(\{E\mathbin{\Vert} I\}\),\allowbreak{} \(\{E\mathbin{\Vert} \sigma_{y}\}\),\allowbreak{} \(\{C_{2\perp}\Theta\mathbin{\Vert} C_{2z}\}\),\allowbreak{} \(\{C_{2\perp}\Theta\mathbin{\Vert} C_{2x}\}\),\allowbreak{} \(\{C_{2\perp}\Theta\mathbin{\Vert} \sigma_{z}\}\),\allowbreak{} \(\{C_{2\perp}\Theta\mathbin{\Vert} \sigma_{x}\}\)\(\bigr\}\)}{
  \MOOJointRow{\{E\mathbin{\Vert} E\}}{(0,1,0)}{0}{0}{(0,0,0)}{(0,M_{1},0)}
  \MOOJointRow{\{E\mathbin{\Vert} C_{2z}\}}{(0,-1,0)}{0}{0}{(0,0,0)}{(0,-M_{1},0)}
  \MOOJointRow{\{E\mathbin{\Vert} C_{4z}^{+}\}}{(-1,0,0)}{0}{0}{(0,0,0)}{(-M_{1},0,0)}
  \MOOJointRow{\{E\mathbin{\Vert} C_{4z}^{-}\}}{(1,0,0)}{0}{0}{(0,0,0)}{(M_{1},0,0)}
}
\MOOJointClass{4}{c}{\(G_{c}=\bigl\{\)\(\{E\mathbin{\Vert} E\}\),\allowbreak{} \(\{E\mathbin{\Vert} C_{2b}\}\),\allowbreak{} \(\{E\mathbin{\Vert} I\}\),\allowbreak{} \(\{E\mathbin{\Vert} \sigma_{db}\}\),\allowbreak{} \(\{C_{2\perp}\Theta\mathbin{\Vert} C_{2z}\}\),\allowbreak{} \(\{C_{2\perp}\Theta\mathbin{\Vert} C_{2a}\}\),\allowbreak{} \(\{C_{2\perp}\Theta\mathbin{\Vert} \sigma_{z}\}\),\allowbreak{} \(\{C_{2\perp}\Theta\mathbin{\Vert} \sigma_{da}\}\)\(\bigr\}\)}{
  \MOOJointRow{\{E\mathbin{\Vert} E\}}{(1,-1,0)}{0}{0}{(0,0,0)}{(-M_{1},M_{1},0)}
  \MOOJointRow{\{E\mathbin{\Vert} C_{2z}\}}{(-1,1,0)}{0}{0}{(0,0,0)}{(M_{1},-M_{1},0)}
  \MOOJointRow{\{E\mathbin{\Vert} C_{4z}^{+}\}}{(1,1,0)}{0}{0}{(0,0,0)}{(-M_{1},-M_{1},0)}
  \MOOJointRow{\{E\mathbin{\Vert} C_{4z}^{-}\}}{(-1,-1,0)}{0}{0}{(0,0,0)}{(M_{1},M_{1},0)}
}
\MOOJointClass{8}{d}{\(G_{d}=\bigl\{\)\(\{E\mathbin{\Vert} E\}\),\allowbreak{} \(\{E\mathbin{\Vert} I\}\),\allowbreak{} \(\{C_{2\perp}\Theta\mathbin{\Vert} C_{2z}\}\),\allowbreak{} \(\{C_{2\perp}\Theta\mathbin{\Vert} \sigma_{z}\}\)\(\bigr\}\)}{
  \MOOJointRow{\{E\mathbin{\Vert} E\}}{(n_{x},n_{y},0)}{0}{0}{(0,0,0)}{(M_{2},M_{1},0)}
  \MOOJointRow{\{E\mathbin{\Vert} C_{2z}\}}{(-n_{x},-n_{y},0)}{0}{0}{(0,0,0)}{(-M_{2},-M_{1},0)}
  \MOOJointRow{\{E\mathbin{\Vert} C_{4z}^{+}\}}{(-n_{y},n_{x},0)}{0}{0}{(0,0,0)}{(-M_{1},M_{2},0)}
  \MOOJointRow{\{E\mathbin{\Vert} C_{4z}^{-}\}}{(n_{y},-n_{x},0)}{0}{0}{(0,0,0)}{(M_{1},-M_{2},0)}
  \MOOJointRow{\{E\mathbin{\Vert} C_{2y}\}}{(-n_{x},n_{y},0)}{0}{0}{(0,0,0)}{(-M_{2},M_{1},0)}
  \MOOJointRow{\{E\mathbin{\Vert} C_{2x}\}}{(n_{x},-n_{y},0)}{0}{0}{(0,0,0)}{(M_{2},-M_{1},0)}
  \MOOJointRow{\{E\mathbin{\Vert} C_{2a}\}}{(n_{y},n_{x},0)}{0}{0}{(0,0,0)}{(M_{1},M_{2},0)}
  \MOOJointRow{\{E\mathbin{\Vert} C_{2b}\}}{(-n_{y},-n_{x},0)}{0}{0}{(0,0,0)}{(-M_{1},-M_{2},0)}
}
\MOOJointClass{8}{e}{\(G_{e}=\bigl\{\)\(\{E\mathbin{\Vert} E\}\),\allowbreak{} \(\{E\mathbin{\Vert} I\}\),\allowbreak{} \(\{C_{2\perp}\Theta\mathbin{\Vert} C_{2y}\}\),\allowbreak{} \(\{C_{2\perp}\Theta\mathbin{\Vert} \sigma_{y}\}\)\(\bigr\}\)}{
  \MOOJointRow{\{E\mathbin{\Vert} E\}}{(n_{x},0,n_{z})}{0}{0}{(0,0,0)}{(M_{2},0,M_{1})}
  \MOOJointRow{\{E\mathbin{\Vert} C_{2z}\}}{(-n_{x},0,n_{z})}{0}{0}{(0,0,0)}{(-M_{2},0,M_{1})}
  \MOOJointRow{\{E\mathbin{\Vert} C_{4z}^{+}\}}{(0,n_{x},n_{z})}{0}{0}{(0,0,0)}{(0,M_{2},M_{1})}
  \MOOJointRow{\{E\mathbin{\Vert} C_{4z}^{-}\}}{(0,-n_{x},n_{z})}{0}{0}{(0,0,0)}{(0,-M_{2},M_{1})}
  \MOOJointRow{\{E\mathbin{\Vert} C_{2y}\}}{(-n_{x},0,-n_{z})}{0}{0}{(0,0,0)}{(-M_{2},0,-M_{1})}
  \MOOJointRow{\{E\mathbin{\Vert} C_{2x}\}}{(n_{x},0,-n_{z})}{0}{0}{(0,0,0)}{(M_{2},0,-M_{1})}
  \MOOJointRow{\{E\mathbin{\Vert} C_{2a}\}}{(0,n_{x},-n_{z})}{0}{0}{(0,0,0)}{(0,M_{2},-M_{1})}
  \MOOJointRow{\{E\mathbin{\Vert} C_{2b}\}}{(0,-n_{x},-n_{z})}{0}{0}{(0,0,0)}{(0,-M_{2},-M_{1})}
}
\MOOJointClass{8}{f}{\(G_{f}=\bigl\{\)\(\{E\mathbin{\Vert} E\}\),\allowbreak{} \(\{E\mathbin{\Vert} I\}\),\allowbreak{} \(\{C_{2\perp}\Theta\mathbin{\Vert} C_{2b}\}\),\allowbreak{} \(\{C_{2\perp}\Theta\mathbin{\Vert} \sigma_{db}\}\)\(\bigr\}\)}{
  \MOOJointRow{\{E\mathbin{\Vert} E\}}{(n_{x},n_{x},n_{z})}{0}{0}{(0,0,0)}{(M_{2},M_{2},M_{1})}
  \MOOJointRow{\{E\mathbin{\Vert} C_{2z}\}}{(-n_{x},-n_{x},n_{z})}{0}{0}{(0,0,0)}{(-M_{2},-M_{2},M_{1})}
  \MOOJointRow{\{E\mathbin{\Vert} C_{4z}^{+}\}}{(-n_{x},n_{x},n_{z})}{0}{0}{(0,0,0)}{(-M_{2},M_{2},M_{1})}
  \MOOJointRow{\{E\mathbin{\Vert} C_{4z}^{-}\}}{(n_{x},-n_{x},n_{z})}{0}{0}{(0,0,0)}{(M_{2},-M_{2},M_{1})}
  \MOOJointRow{\{E\mathbin{\Vert} C_{2y}\}}{(-n_{x},n_{x},-n_{z})}{0}{0}{(0,0,0)}{(-M_{2},M_{2},-M_{1})}
  \MOOJointRow{\{E\mathbin{\Vert} C_{2x}\}}{(n_{x},-n_{x},-n_{z})}{0}{0}{(0,0,0)}{(M_{2},-M_{2},-M_{1})}
  \MOOJointRow{\{E\mathbin{\Vert} C_{2a}\}}{(n_{x},n_{x},-n_{z})}{0}{0}{(0,0,0)}{(M_{2},M_{2},-M_{1})}
  \MOOJointRow{\{E\mathbin{\Vert} C_{2b}\}}{(-n_{x},-n_{x},-n_{z})}{0}{0}{(0,0,0)}{(-M_{2},-M_{2},-M_{1})}
}
\MOOJointClass{16}{g}{\(G_{g}=\bigl\{\)\(\{E\mathbin{\Vert} E\}\),\allowbreak{} \(\{E\mathbin{\Vert} I\}\)\(\bigr\}\)}{
  \MOOJointRow{\{E\mathbin{\Vert} E\}}{(n_{x},n_{y},n_{z})}{0}{0}{(0,0,0)}{(M_{3},M_{2},M_{1})}
  \MOOJointRow{\{E\mathbin{\Vert} C_{2z}\}}{(-n_{x},-n_{y},n_{z})}{0}{0}{(0,0,0)}{(-M_{3},-M_{2},M_{1})}
  \MOOJointRow{\{E\mathbin{\Vert} C_{4z}^{+}\}}{(-n_{y},n_{x},n_{z})}{0}{0}{(0,0,0)}{(-M_{2},M_{3},M_{1})}
  \MOOJointRow{\{E\mathbin{\Vert} C_{4z}^{-}\}}{(n_{y},-n_{x},n_{z})}{0}{0}{(0,0,0)}{(M_{2},-M_{3},M_{1})}
  \MOOJointRow{\{E\mathbin{\Vert} C_{2y}\}}{(-n_{x},n_{y},-n_{z})}{0}{0}{(0,0,0)}{(-M_{3},M_{2},-M_{1})}
  \MOOJointRow{\{E\mathbin{\Vert} C_{2x}\}}{(n_{x},-n_{y},-n_{z})}{0}{0}{(0,0,0)}{(M_{3},-M_{2},-M_{1})}
  \MOOJointRow{\{E\mathbin{\Vert} C_{2a}\}}{(n_{y},n_{x},-n_{z})}{0}{0}{(0,0,0)}{(M_{2},M_{3},-M_{1})}
  \MOOJointRow{\{E\mathbin{\Vert} C_{2b}\}}{(-n_{y},-n_{x},-n_{z})}{0}{0}{(0,0,0)}{(-M_{2},-M_{3},-M_{1})}
  \MOOJointRow{\{C_{2\perp}\Theta\mathbin{\Vert} E\}}{(-n_{x},-n_{y},-n_{z})}{0}{0}{(0,0,0)}{(-M_{3},-M_{2},-M_{1})}
  \MOOJointRow{\{C_{2\perp}\Theta\mathbin{\Vert} C_{2z}\}}{(n_{x},n_{y},-n_{z})}{0}{0}{(0,0,0)}{(M_{3},M_{2},-M_{1})}
  \MOOJointRow{\{C_{2\perp}\Theta\mathbin{\Vert} C_{4z}^{+}\}}{(n_{y},-n_{x},-n_{z})}{0}{0}{(0,0,0)}{(M_{2},-M_{3},-M_{1})}
  \MOOJointRow{\{C_{2\perp}\Theta\mathbin{\Vert} C_{4z}^{-}\}}{(-n_{y},n_{x},-n_{z})}{0}{0}{(0,0,0)}{(-M_{2},M_{3},-M_{1})}
  \MOOJointRow{\{C_{2\perp}\Theta\mathbin{\Vert} C_{2y}\}}{(n_{x},-n_{y},n_{z})}{0}{0}{(0,0,0)}{(M_{3},-M_{2},M_{1})}
  \MOOJointRow{\{C_{2\perp}\Theta\mathbin{\Vert} C_{2x}\}}{(-n_{x},n_{y},n_{z})}{0}{0}{(0,0,0)}{(-M_{3},M_{2},M_{1})}
  \MOOJointRow{\{C_{2\perp}\Theta\mathbin{\Vert} C_{2a}\}}{(-n_{y},-n_{x},n_{z})}{0}{0}{(0,0,0)}{(-M_{2},-M_{3},M_{1})}
  \MOOJointRow{\{C_{2\perp}\Theta\mathbin{\Vert} C_{2b}\}}{(n_{y},n_{x},n_{z})}{0}{0}{(0,0,0)}{(M_{2},M_{3},M_{1})}
}
\MOOJointEndTable

\MOOJointTable{Wyckoff MOOs and tensorial forms for \mbox{\texttt{123.1.2.1.L}}, \mbox{\texttt{124.1.2.1.L}}, \mbox{\texttt{125.1.2.1.L}}, \mbox{\texttt{126.1.2.1.L}}, \mbox{\texttt{127.1.2.1.L}}, \mbox{\texttt{128.1.2.1.L}}, \mbox{\texttt{129.1.2.1.L}}, \mbox{\texttt{130.1.2.1.L}}, \mbox{\texttt{131.1.2.1.L}}, \mbox{\texttt{132.1.2.1.L}}, \mbox{\texttt{133.1.2.1.L}}, \mbox{\texttt{134.1.2.1.L}}, \mbox{\texttt{135.1.2.1.L}}, \mbox{\texttt{136.1.2.1.L}}, \mbox{\texttt{137.1.2.1.L}}, \mbox{\texttt{138.1.2.1.L}}, \mbox{\texttt{139.1.2.2.L}}, \mbox{\texttt{140.1.2.2.L}}, \mbox{\texttt{141.1.2.2.L}}, \mbox{\texttt{142.1.2.2.L}}}{tab:magnetic-orientation-073,tab:moo-responses-073}
\MOOJointClass{2}{a}{\(G_{a}=\bigl\{\)\(\{E\mathbin{\Vert} E\}\),\allowbreak{} \(\{E\mathbin{\Vert} C_{2z}\}\),\allowbreak{} \(\{E\mathbin{\Vert} S_{4z}^{-}\}\),\allowbreak{} \(\{E\mathbin{\Vert} S_{4z}^{+}\}\),\allowbreak{} \(\{\Theta\mathbin{\Vert} C_{4z}^{+}\}\),\allowbreak{} \(\{\Theta\mathbin{\Vert} C_{4z}^{-}\}\),\allowbreak{} \(\{\Theta\mathbin{\Vert} \sigma_{z}\}\),\allowbreak{} \(\{\Theta\mathbin{\Vert} I\}\),\allowbreak{} \(\{C_{2\perp}\Theta\mathbin{\Vert} \sigma_{y}\}\),\allowbreak{} \(\{C_{2\perp}\Theta\mathbin{\Vert} \sigma_{x}\}\),\allowbreak{} \(\{C_{2\perp}\Theta\mathbin{\Vert} C_{2a}\}\),\allowbreak{} \(\{C_{2\perp}\Theta\mathbin{\Vert} C_{2b}\}\),\allowbreak{} \(\{C_{2\perp}\mathbin{\Vert} \sigma_{db}\}\),\allowbreak{} \(\{C_{2\perp}\mathbin{\Vert} \sigma_{da}\}\),\allowbreak{} \(\{C_{2\perp}\mathbin{\Vert} C_{2y}\}\),\allowbreak{} \(\{C_{2\perp}\mathbin{\Vert} C_{2x}\}\)\(\bigr\}\)}{
  \MOOJointRow{\{E\mathbin{\Vert} E\}}{(0,0,1)}{0}{0}{(0,0,0)}{(0,0,0)}
  \MOOJointRow{\{E\mathbin{\Vert} \sigma_{y}\}}{(0,0,-1)}{0}{0}{(0,0,0)}{(0,0,0)}
}
\MOOJointClass{4}{b}{\(G_{b}=\bigl\{\)\(\{E\mathbin{\Vert} E\}\),\allowbreak{} \(\{E\mathbin{\Vert} \sigma_{y}\}\),\allowbreak{} \(\{\Theta\mathbin{\Vert} I\}\),\allowbreak{} \(\{\Theta\mathbin{\Vert} C_{2y}\}\),\allowbreak{} \(\{C_{2\perp}\Theta\mathbin{\Vert} C_{2z}\}\),\allowbreak{} \(\{C_{2\perp}\Theta\mathbin{\Vert} \sigma_{x}\}\),\allowbreak{} \(\{C_{2\perp}\mathbin{\Vert} \sigma_{z}\}\),\allowbreak{} \(\{C_{2\perp}\mathbin{\Vert} C_{2x}\}\)\(\bigr\}\)}{
  \MOOJointRow{\{E\mathbin{\Vert} E\}}{(0,1,0)}{0}{0}{(0,0,0)}{(0,0,0)}
  \MOOJointRow{\{E\mathbin{\Vert} C_{2z}\}}{(0,-1,0)}{0}{0}{(0,0,0)}{(0,0,0)}
  \MOOJointRow{\{E\mathbin{\Vert} S_{4z}^{-}\}}{(-1,0,0)}{0}{0}{(0,0,0)}{(0,0,0)}
  \MOOJointRow{\{E\mathbin{\Vert} S_{4z}^{+}\}}{(1,0,0)}{0}{0}{(0,0,0)}{(0,0,0)}
}
\MOOJointClass{4}{c}{\(G_{c}=\bigl\{\)\(\{E\mathbin{\Vert} E\}\),\allowbreak{} \(\{E\mathbin{\Vert} C_{2b}\}\),\allowbreak{} \(\{\Theta\mathbin{\Vert} I\}\),\allowbreak{} \(\{\Theta\mathbin{\Vert} \sigma_{db}\}\),\allowbreak{} \(\{C_{2\perp}\Theta\mathbin{\Vert} C_{2z}\}\),\allowbreak{} \(\{C_{2\perp}\Theta\mathbin{\Vert} C_{2a}\}\),\allowbreak{} \(\{C_{2\perp}\mathbin{\Vert} \sigma_{z}\}\),\allowbreak{} \(\{C_{2\perp}\mathbin{\Vert} \sigma_{da}\}\)\(\bigr\}\)}{
  \MOOJointRow{\{E\mathbin{\Vert} E\}}{(1,-1,0)}{0}{0}{(0,0,0)}{(0,0,0)}
  \MOOJointRow{\{E\mathbin{\Vert} C_{2z}\}}{(-1,1,0)}{0}{0}{(0,0,0)}{(0,0,0)}
  \MOOJointRow{\{E\mathbin{\Vert} S_{4z}^{-}\}}{(1,1,0)}{0}{0}{(0,0,0)}{(0,0,0)}
  \MOOJointRow{\{E\mathbin{\Vert} S_{4z}^{+}\}}{(-1,-1,0)}{0}{0}{(0,0,0)}{(0,0,0)}
}
\MOOJointClass{8}{d}{\(G_{d}=\bigl\{\)\(\{E\mathbin{\Vert} E\}\),\allowbreak{} \(\{\Theta\mathbin{\Vert} I\}\),\allowbreak{} \(\{C_{2\perp}\Theta\mathbin{\Vert} C_{2z}\}\),\allowbreak{} \(\{C_{2\perp}\mathbin{\Vert} \sigma_{z}\}\)\(\bigr\}\)}{
  \MOOJointRow{\{E\mathbin{\Vert} E\}}{(n_{x},n_{y},0)}{0}{0}{(0,0,0)}{(0,0,0)}
  \MOOJointRow{\{E\mathbin{\Vert} C_{2z}\}}{(-n_{x},-n_{y},0)}{0}{0}{(0,0,0)}{(0,0,0)}
  \MOOJointRow{\{E\mathbin{\Vert} S_{4z}^{-}\}}{(-n_{y},n_{x},0)}{0}{0}{(0,0,0)}{(0,0,0)}
  \MOOJointRow{\{E\mathbin{\Vert} S_{4z}^{+}\}}{(n_{y},-n_{x},0)}{0}{0}{(0,0,0)}{(0,0,0)}
  \MOOJointRow{\{E\mathbin{\Vert} \sigma_{y}\}}{(-n_{x},n_{y},0)}{0}{0}{(0,0,0)}{(0,0,0)}
  \MOOJointRow{\{E\mathbin{\Vert} \sigma_{x}\}}{(n_{x},-n_{y},0)}{0}{0}{(0,0,0)}{(0,0,0)}
  \MOOJointRow{\{E\mathbin{\Vert} C_{2a}\}}{(n_{y},n_{x},0)}{0}{0}{(0,0,0)}{(0,0,0)}
  \MOOJointRow{\{E\mathbin{\Vert} C_{2b}\}}{(-n_{y},-n_{x},0)}{0}{0}{(0,0,0)}{(0,0,0)}
}
\MOOJointClass{8}{e}{\(G_{e}=\bigl\{\)\(\{E\mathbin{\Vert} E\}\),\allowbreak{} \(\{\Theta\mathbin{\Vert} I\}\),\allowbreak{} \(\{C_{2\perp}\Theta\mathbin{\Vert} \sigma_{y}\}\),\allowbreak{} \(\{C_{2\perp}\mathbin{\Vert} C_{2y}\}\)\(\bigr\}\)}{
  \MOOJointRow{\{E\mathbin{\Vert} E\}}{(n_{x},0,n_{z})}{0}{B}{(0,0,0)}{(0,0,0)}
  \MOOJointRow{\{E\mathbin{\Vert} C_{2z}\}}{(-n_{x},0,n_{z})}{0}{B}{(0,0,0)}{(0,0,0)}
  \MOOJointRow{\{E\mathbin{\Vert} S_{4z}^{-}\}}{(0,n_{x},n_{z})}{0}{-B}{(0,0,0)}{(0,0,0)}
  \MOOJointRow{\{E\mathbin{\Vert} S_{4z}^{+}\}}{(0,-n_{x},n_{z})}{0}{-B}{(0,0,0)}{(0,0,0)}
  \MOOJointRow{\{E\mathbin{\Vert} \sigma_{y}\}}{(-n_{x},0,-n_{z})}{0}{-B}{(0,0,0)}{(0,0,0)}
  \MOOJointRow{\{E\mathbin{\Vert} \sigma_{x}\}}{(n_{x},0,-n_{z})}{0}{-B}{(0,0,0)}{(0,0,0)}
  \MOOJointRow{\{E\mathbin{\Vert} C_{2a}\}}{(0,n_{x},-n_{z})}{0}{B}{(0,0,0)}{(0,0,0)}
  \MOOJointRow{\{E\mathbin{\Vert} C_{2b}\}}{(0,-n_{x},-n_{z})}{0}{B}{(0,0,0)}{(0,0,0)}
}
\MOOJointClass{8}{f}{\(G_{f}=\bigl\{\)\(\{E\mathbin{\Vert} E\}\),\allowbreak{} \(\{\Theta\mathbin{\Vert} I\}\),\allowbreak{} \(\{C_{2\perp}\Theta\mathbin{\Vert} C_{2b}\}\),\allowbreak{} \(\{C_{2\perp}\mathbin{\Vert} \sigma_{db}\}\)\(\bigr\}\)}{
  \MOOJointRow{\{E\mathbin{\Vert} E\}}{(n_{x},n_{x},n_{z})}{0}{0}{(0,0,0)}{(0,0,0)}
  \MOOJointRow{\{E\mathbin{\Vert} C_{2z}\}}{(-n_{x},-n_{x},n_{z})}{0}{0}{(0,0,0)}{(0,0,0)}
  \MOOJointRow{\{E\mathbin{\Vert} S_{4z}^{-}\}}{(-n_{x},n_{x},n_{z})}{0}{0}{(0,0,0)}{(0,0,0)}
  \MOOJointRow{\{E\mathbin{\Vert} S_{4z}^{+}\}}{(n_{x},-n_{x},n_{z})}{0}{0}{(0,0,0)}{(0,0,0)}
  \MOOJointRow{\{E\mathbin{\Vert} \sigma_{y}\}}{(-n_{x},n_{x},-n_{z})}{0}{0}{(0,0,0)}{(0,0,0)}
  \MOOJointRow{\{E\mathbin{\Vert} \sigma_{x}\}}{(n_{x},-n_{x},-n_{z})}{0}{0}{(0,0,0)}{(0,0,0)}
  \MOOJointRow{\{E\mathbin{\Vert} C_{2a}\}}{(n_{x},n_{x},-n_{z})}{0}{0}{(0,0,0)}{(0,0,0)}
  \MOOJointRow{\{E\mathbin{\Vert} C_{2b}\}}{(-n_{x},-n_{x},-n_{z})}{0}{0}{(0,0,0)}{(0,0,0)}
}
\MOOJointClass{16}{g}{\(G_{g}=\bigl\{\)\(\{E\mathbin{\Vert} E\}\),\allowbreak{} \(\{\Theta\mathbin{\Vert} I\}\)\(\bigr\}\)}{
  \MOOJointRow{\{E\mathbin{\Vert} E\}}{(n_{x},n_{y},n_{z})}{0}{B}{(0,0,0)}{(0,0,0)}
  \MOOJointRow{\{E\mathbin{\Vert} C_{2z}\}}{(-n_{x},-n_{y},n_{z})}{0}{B}{(0,0,0)}{(0,0,0)}
  \MOOJointRow{\{E\mathbin{\Vert} S_{4z}^{-}\}}{(-n_{y},n_{x},n_{z})}{0}{-B}{(0,0,0)}{(0,0,0)}
  \MOOJointRow{\{E\mathbin{\Vert} S_{4z}^{+}\}}{(n_{y},-n_{x},n_{z})}{0}{-B}{(0,0,0)}{(0,0,0)}
  \MOOJointRow{\{E\mathbin{\Vert} \sigma_{y}\}}{(-n_{x},n_{y},-n_{z})}{0}{-B}{(0,0,0)}{(0,0,0)}
  \MOOJointRow{\{E\mathbin{\Vert} \sigma_{x}\}}{(n_{x},-n_{y},-n_{z})}{0}{-B}{(0,0,0)}{(0,0,0)}
  \MOOJointRow{\{E\mathbin{\Vert} C_{2a}\}}{(n_{y},n_{x},-n_{z})}{0}{B}{(0,0,0)}{(0,0,0)}
  \MOOJointRow{\{E\mathbin{\Vert} C_{2b}\}}{(-n_{y},-n_{x},-n_{z})}{0}{B}{(0,0,0)}{(0,0,0)}
  \MOOJointRow{\{C_{2\perp}\Theta\mathbin{\Vert} E\}}{(-n_{x},-n_{y},-n_{z})}{0}{-B}{(0,0,0)}{(0,0,0)}
  \MOOJointRow{\{C_{2\perp}\Theta\mathbin{\Vert} C_{2z}\}}{(n_{x},n_{y},-n_{z})}{0}{-B}{(0,0,0)}{(0,0,0)}
  \MOOJointRow{\{C_{2\perp}\Theta\mathbin{\Vert} S_{4z}^{-}\}}{(n_{y},-n_{x},-n_{z})}{0}{B}{(0,0,0)}{(0,0,0)}
  \MOOJointRow{\{C_{2\perp}\Theta\mathbin{\Vert} S_{4z}^{+}\}}{(-n_{y},n_{x},-n_{z})}{0}{B}{(0,0,0)}{(0,0,0)}
  \MOOJointRow{\{C_{2\perp}\Theta\mathbin{\Vert} \sigma_{y}\}}{(n_{x},-n_{y},n_{z})}{0}{B}{(0,0,0)}{(0,0,0)}
  \MOOJointRow{\{C_{2\perp}\Theta\mathbin{\Vert} \sigma_{x}\}}{(-n_{x},n_{y},n_{z})}{0}{B}{(0,0,0)}{(0,0,0)}
  \MOOJointRow{\{C_{2\perp}\Theta\mathbin{\Vert} C_{2a}\}}{(-n_{y},-n_{x},n_{z})}{0}{-B}{(0,0,0)}{(0,0,0)}
  \MOOJointRow{\{C_{2\perp}\Theta\mathbin{\Vert} C_{2b}\}}{(n_{y},n_{x},n_{z})}{0}{-B}{(0,0,0)}{(0,0,0)}
}
\MOOJointEndTable

\MOOJointTable{Wyckoff MOOs and tensorial forms for \mbox{\texttt{123.1.2.2.L}}, \mbox{\texttt{124.1.2.2.L}}, \mbox{\texttt{125.1.2.2.L}}, \mbox{\texttt{126.1.2.2.L}}, \mbox{\texttt{127.1.2.2.L}}, \mbox{\texttt{128.1.2.2.L}}, \mbox{\texttt{129.1.2.2.L}}, \mbox{\texttt{130.1.2.2.L}}, \mbox{\texttt{131.1.2.2.L}}, \mbox{\texttt{132.1.2.2.L}}, \mbox{\texttt{133.1.2.2.L}}, \mbox{\texttt{134.1.2.2.L}}, \mbox{\texttt{135.1.2.2.L}}, \mbox{\texttt{136.1.2.2.L}}, \mbox{\texttt{137.1.2.2.L}}, \mbox{\texttt{138.1.2.2.L}}, \mbox{\texttt{139.1.2.1.L}}, \mbox{\texttt{140.1.2.1.L}}, \mbox{\texttt{141.1.2.1.L}}, \mbox{\texttt{142.1.2.1.L}}}{tab:magnetic-orientation-074,tab:moo-responses-074}
\MOOJointClass{2}{a}{\(G_{a}=\bigl\{\)\(\{E\mathbin{\Vert} E\}\),\allowbreak{} \(\{E\mathbin{\Vert} C_{2z}\}\),\allowbreak{} \(\{E\mathbin{\Vert} S_{4z}^{-}\}\),\allowbreak{} \(\{E\mathbin{\Vert} S_{4z}^{+}\}\),\allowbreak{} \(\{\Theta\mathbin{\Vert} C_{4z}^{+}\}\),\allowbreak{} \(\{\Theta\mathbin{\Vert} C_{4z}^{-}\}\),\allowbreak{} \(\{\Theta\mathbin{\Vert} \sigma_{z}\}\),\allowbreak{} \(\{\Theta\mathbin{\Vert} I\}\),\allowbreak{} \(\{C_{2\perp}\Theta\mathbin{\Vert} C_{2y}\}\),\allowbreak{} \(\{C_{2\perp}\Theta\mathbin{\Vert} C_{2x}\}\),\allowbreak{} \(\{C_{2\perp}\Theta\mathbin{\Vert} \sigma_{da}\}\),\allowbreak{} \(\{C_{2\perp}\Theta\mathbin{\Vert} \sigma_{db}\}\),\allowbreak{} \(\{C_{2\perp}\mathbin{\Vert} C_{2b}\}\),\allowbreak{} \(\{C_{2\perp}\mathbin{\Vert} C_{2a}\}\),\allowbreak{} \(\{C_{2\perp}\mathbin{\Vert} \sigma_{y}\}\),\allowbreak{} \(\{C_{2\perp}\mathbin{\Vert} \sigma_{x}\}\)\(\bigr\}\)}{
  \MOOJointRow{\{E\mathbin{\Vert} E\}}{(0,0,1)}{0}{0}{(0,0,0)}{(0,0,0)}
  \MOOJointRow{\{E\mathbin{\Vert} C_{2y}\}}{(0,0,-1)}{0}{0}{(0,0,0)}{(0,0,0)}
}
\MOOJointClass{4}{b}{\(G_{b}=\bigl\{\)\(\{E\mathbin{\Vert} E\}\),\allowbreak{} \(\{E\mathbin{\Vert} C_{2y}\}\),\allowbreak{} \(\{\Theta\mathbin{\Vert} I\}\),\allowbreak{} \(\{\Theta\mathbin{\Vert} \sigma_{y}\}\),\allowbreak{} \(\{C_{2\perp}\Theta\mathbin{\Vert} C_{2z}\}\),\allowbreak{} \(\{C_{2\perp}\Theta\mathbin{\Vert} C_{2x}\}\),\allowbreak{} \(\{C_{2\perp}\mathbin{\Vert} \sigma_{z}\}\),\allowbreak{} \(\{C_{2\perp}\mathbin{\Vert} \sigma_{x}\}\)\(\bigr\}\)}{
  \MOOJointRow{\{E\mathbin{\Vert} E\}}{(0,1,0)}{0}{0}{(0,0,0)}{(0,0,0)}
  \MOOJointRow{\{E\mathbin{\Vert} C_{2z}\}}{(0,-1,0)}{0}{0}{(0,0,0)}{(0,0,0)}
  \MOOJointRow{\{E\mathbin{\Vert} S_{4z}^{-}\}}{(-1,0,0)}{0}{0}{(0,0,0)}{(0,0,0)}
  \MOOJointRow{\{E\mathbin{\Vert} S_{4z}^{+}\}}{(1,0,0)}{0}{0}{(0,0,0)}{(0,0,0)}
}
\MOOJointClass{4}{c}{\(G_{c}=\bigl\{\)\(\{E\mathbin{\Vert} E\}\),\allowbreak{} \(\{E\mathbin{\Vert} \sigma_{db}\}\),\allowbreak{} \(\{\Theta\mathbin{\Vert} I\}\),\allowbreak{} \(\{\Theta\mathbin{\Vert} C_{2b}\}\),\allowbreak{} \(\{C_{2\perp}\Theta\mathbin{\Vert} C_{2z}\}\),\allowbreak{} \(\{C_{2\perp}\Theta\mathbin{\Vert} \sigma_{da}\}\),\allowbreak{} \(\{C_{2\perp}\mathbin{\Vert} \sigma_{z}\}\),\allowbreak{} \(\{C_{2\perp}\mathbin{\Vert} C_{2a}\}\)\(\bigr\}\)}{
  \MOOJointRow{\{E\mathbin{\Vert} E\}}{(1,-1,0)}{0}{0}{(0,0,0)}{(0,0,0)}
  \MOOJointRow{\{E\mathbin{\Vert} C_{2z}\}}{(-1,1,0)}{0}{0}{(0,0,0)}{(0,0,0)}
  \MOOJointRow{\{E\mathbin{\Vert} S_{4z}^{-}\}}{(1,1,0)}{0}{0}{(0,0,0)}{(0,0,0)}
  \MOOJointRow{\{E\mathbin{\Vert} S_{4z}^{+}\}}{(-1,-1,0)}{0}{0}{(0,0,0)}{(0,0,0)}
}
\MOOJointClass{8}{d}{\(G_{d}=\bigl\{\)\(\{E\mathbin{\Vert} E\}\),\allowbreak{} \(\{\Theta\mathbin{\Vert} I\}\),\allowbreak{} \(\{C_{2\perp}\Theta\mathbin{\Vert} C_{2z}\}\),\allowbreak{} \(\{C_{2\perp}\mathbin{\Vert} \sigma_{z}\}\)\(\bigr\}\)}{
  \MOOJointRow{\{E\mathbin{\Vert} E\}}{(n_{x},n_{y},0)}{0}{0}{(0,0,0)}{(0,0,0)}
  \MOOJointRow{\{E\mathbin{\Vert} C_{2z}\}}{(-n_{x},-n_{y},0)}{0}{0}{(0,0,0)}{(0,0,0)}
  \MOOJointRow{\{E\mathbin{\Vert} S_{4z}^{-}\}}{(-n_{y},n_{x},0)}{0}{0}{(0,0,0)}{(0,0,0)}
  \MOOJointRow{\{E\mathbin{\Vert} S_{4z}^{+}\}}{(n_{y},-n_{x},0)}{0}{0}{(0,0,0)}{(0,0,0)}
  \MOOJointRow{\{E\mathbin{\Vert} C_{2y}\}}{(-n_{x},n_{y},0)}{0}{0}{(0,0,0)}{(0,0,0)}
  \MOOJointRow{\{E\mathbin{\Vert} C_{2x}\}}{(n_{x},-n_{y},0)}{0}{0}{(0,0,0)}{(0,0,0)}
  \MOOJointRow{\{E\mathbin{\Vert} \sigma_{da}\}}{(n_{y},n_{x},0)}{0}{0}{(0,0,0)}{(0,0,0)}
  \MOOJointRow{\{E\mathbin{\Vert} \sigma_{db}\}}{(-n_{y},-n_{x},0)}{0}{0}{(0,0,0)}{(0,0,0)}
}
\MOOJointClass{8}{e}{\(G_{e}=\bigl\{\)\(\{E\mathbin{\Vert} E\}\),\allowbreak{} \(\{\Theta\mathbin{\Vert} I\}\),\allowbreak{} \(\{C_{2\perp}\Theta\mathbin{\Vert} C_{2y}\}\),\allowbreak{} \(\{C_{2\perp}\mathbin{\Vert} \sigma_{y}\}\)\(\bigr\}\)}{
  \MOOJointRow{\{E\mathbin{\Vert} E\}}{(n_{x},0,n_{z})}{0}{0}{(0,0,0)}{(0,0,0)}
  \MOOJointRow{\{E\mathbin{\Vert} C_{2z}\}}{(-n_{x},0,n_{z})}{0}{0}{(0,0,0)}{(0,0,0)}
  \MOOJointRow{\{E\mathbin{\Vert} S_{4z}^{-}\}}{(0,n_{x},n_{z})}{0}{0}{(0,0,0)}{(0,0,0)}
  \MOOJointRow{\{E\mathbin{\Vert} S_{4z}^{+}\}}{(0,-n_{x},n_{z})}{0}{0}{(0,0,0)}{(0,0,0)}
  \MOOJointRow{\{E\mathbin{\Vert} C_{2y}\}}{(-n_{x},0,-n_{z})}{0}{0}{(0,0,0)}{(0,0,0)}
  \MOOJointRow{\{E\mathbin{\Vert} C_{2x}\}}{(n_{x},0,-n_{z})}{0}{0}{(0,0,0)}{(0,0,0)}
  \MOOJointRow{\{E\mathbin{\Vert} \sigma_{da}\}}{(0,n_{x},-n_{z})}{0}{0}{(0,0,0)}{(0,0,0)}
  \MOOJointRow{\{E\mathbin{\Vert} \sigma_{db}\}}{(0,-n_{x},-n_{z})}{0}{0}{(0,0,0)}{(0,0,0)}
}
\MOOJointClass{8}{f}{\(G_{f}=\bigl\{\)\(\{E\mathbin{\Vert} E\}\),\allowbreak{} \(\{\Theta\mathbin{\Vert} I\}\),\allowbreak{} \(\{C_{2\perp}\Theta\mathbin{\Vert} \sigma_{db}\}\),\allowbreak{} \(\{C_{2\perp}\mathbin{\Vert} C_{2b}\}\)\(\bigr\}\)}{
  \MOOJointRow{\{E\mathbin{\Vert} E\}}{(n_{x},n_{x},n_{z})}{0}{B}{(0,0,0)}{(0,0,0)}
  \MOOJointRow{\{E\mathbin{\Vert} C_{2z}\}}{(-n_{x},-n_{x},n_{z})}{0}{B}{(0,0,0)}{(0,0,0)}
  \MOOJointRow{\{E\mathbin{\Vert} S_{4z}^{-}\}}{(-n_{x},n_{x},n_{z})}{0}{-B}{(0,0,0)}{(0,0,0)}
  \MOOJointRow{\{E\mathbin{\Vert} S_{4z}^{+}\}}{(n_{x},-n_{x},n_{z})}{0}{-B}{(0,0,0)}{(0,0,0)}
  \MOOJointRow{\{E\mathbin{\Vert} C_{2y}\}}{(-n_{x},n_{x},-n_{z})}{0}{B}{(0,0,0)}{(0,0,0)}
  \MOOJointRow{\{E\mathbin{\Vert} C_{2x}\}}{(n_{x},-n_{x},-n_{z})}{0}{B}{(0,0,0)}{(0,0,0)}
  \MOOJointRow{\{E\mathbin{\Vert} \sigma_{da}\}}{(n_{x},n_{x},-n_{z})}{0}{-B}{(0,0,0)}{(0,0,0)}
  \MOOJointRow{\{E\mathbin{\Vert} \sigma_{db}\}}{(-n_{x},-n_{x},-n_{z})}{0}{-B}{(0,0,0)}{(0,0,0)}
}
\MOOJointClass{16}{g}{\(G_{g}=\bigl\{\)\(\{E\mathbin{\Vert} E\}\),\allowbreak{} \(\{\Theta\mathbin{\Vert} I\}\)\(\bigr\}\)}{
  \MOOJointRow{\{E\mathbin{\Vert} E\}}{(n_{x},n_{y},n_{z})}{0}{B}{(0,0,0)}{(0,0,0)}
  \MOOJointRow{\{E\mathbin{\Vert} C_{2z}\}}{(-n_{x},-n_{y},n_{z})}{0}{B}{(0,0,0)}{(0,0,0)}
  \MOOJointRow{\{E\mathbin{\Vert} S_{4z}^{-}\}}{(-n_{y},n_{x},n_{z})}{0}{-B}{(0,0,0)}{(0,0,0)}
  \MOOJointRow{\{E\mathbin{\Vert} S_{4z}^{+}\}}{(n_{y},-n_{x},n_{z})}{0}{-B}{(0,0,0)}{(0,0,0)}
  \MOOJointRow{\{E\mathbin{\Vert} C_{2y}\}}{(-n_{x},n_{y},-n_{z})}{0}{B}{(0,0,0)}{(0,0,0)}
  \MOOJointRow{\{E\mathbin{\Vert} C_{2x}\}}{(n_{x},-n_{y},-n_{z})}{0}{B}{(0,0,0)}{(0,0,0)}
  \MOOJointRow{\{E\mathbin{\Vert} \sigma_{da}\}}{(n_{y},n_{x},-n_{z})}{0}{-B}{(0,0,0)}{(0,0,0)}
  \MOOJointRow{\{E\mathbin{\Vert} \sigma_{db}\}}{(-n_{y},-n_{x},-n_{z})}{0}{-B}{(0,0,0)}{(0,0,0)}
  \MOOJointRow{\{C_{2\perp}\Theta\mathbin{\Vert} E\}}{(-n_{x},-n_{y},-n_{z})}{0}{-B}{(0,0,0)}{(0,0,0)}
  \MOOJointRow{\{C_{2\perp}\Theta\mathbin{\Vert} C_{2z}\}}{(n_{x},n_{y},-n_{z})}{0}{-B}{(0,0,0)}{(0,0,0)}
  \MOOJointRow{\{C_{2\perp}\Theta\mathbin{\Vert} S_{4z}^{-}\}}{(n_{y},-n_{x},-n_{z})}{0}{B}{(0,0,0)}{(0,0,0)}
  \MOOJointRow{\{C_{2\perp}\Theta\mathbin{\Vert} S_{4z}^{+}\}}{(-n_{y},n_{x},-n_{z})}{0}{B}{(0,0,0)}{(0,0,0)}
  \MOOJointRow{\{C_{2\perp}\Theta\mathbin{\Vert} C_{2y}\}}{(n_{x},-n_{y},n_{z})}{0}{-B}{(0,0,0)}{(0,0,0)}
  \MOOJointRow{\{C_{2\perp}\Theta\mathbin{\Vert} C_{2x}\}}{(-n_{x},n_{y},n_{z})}{0}{-B}{(0,0,0)}{(0,0,0)}
  \MOOJointRow{\{C_{2\perp}\Theta\mathbin{\Vert} \sigma_{da}\}}{(-n_{y},-n_{x},n_{z})}{0}{B}{(0,0,0)}{(0,0,0)}
  \MOOJointRow{\{C_{2\perp}\Theta\mathbin{\Vert} \sigma_{db}\}}{(n_{y},n_{x},n_{z})}{0}{B}{(0,0,0)}{(0,0,0)}
}
\MOOJointEndTable

\MOOJointTable{Wyckoff MOOs and tensorial forms for \mbox{\texttt{123.1.2.3.L}}, \mbox{\texttt{124.1.2.3.L}}, \mbox{\texttt{125.1.2.3.L}}, \mbox{\texttt{126.1.2.3.L}}, \mbox{\texttt{127.1.2.3.L}}, \mbox{\texttt{128.1.2.3.L}}, \mbox{\texttt{129.1.2.3.L}}, \mbox{\texttt{130.1.2.3.L}}, \mbox{\texttt{131.1.2.3.L}}, \mbox{\texttt{132.1.2.3.L}}, \mbox{\texttt{133.1.2.3.L}}, \mbox{\texttt{134.1.2.3.L}}, \mbox{\texttt{135.1.2.3.L}}, \mbox{\texttt{136.1.2.3.L}}, \mbox{\texttt{137.1.2.3.L}}, \mbox{\texttt{138.1.2.3.L}}, \mbox{\texttt{139.1.2.3.L}}, \mbox{\texttt{140.1.2.3.L}}, \mbox{\texttt{141.1.2.3.L}}, \mbox{\texttt{142.1.2.3.L}}}{tab:magnetic-orientation-075,tab:moo-responses-075}
\MOOJointClass{2}{a}{\(G_{a}=\bigl\{\)\(\{E\mathbin{\Vert} E\}\),\allowbreak{} \(\{E\mathbin{\Vert} C_{2z}\}\),\allowbreak{} \(\{E\mathbin{\Vert} C_{4z}^{+}\}\),\allowbreak{} \(\{E\mathbin{\Vert} C_{4z}^{-}\}\),\allowbreak{} \(\{\Theta\mathbin{\Vert} I\}\),\allowbreak{} \(\{\Theta\mathbin{\Vert} \sigma_{z}\}\),\allowbreak{} \(\{\Theta\mathbin{\Vert} S_{4z}^{-}\}\),\allowbreak{} \(\{\Theta\mathbin{\Vert} S_{4z}^{+}\}\),\allowbreak{} \(\{C_{2\perp}\Theta\mathbin{\Vert} \sigma_{y}\}\),\allowbreak{} \(\{C_{2\perp}\Theta\mathbin{\Vert} \sigma_{x}\}\),\allowbreak{} \(\{C_{2\perp}\Theta\mathbin{\Vert} \sigma_{da}\}\),\allowbreak{} \(\{C_{2\perp}\Theta\mathbin{\Vert} \sigma_{db}\}\),\allowbreak{} \(\{C_{2\perp}\mathbin{\Vert} C_{2y}\}\),\allowbreak{} \(\{C_{2\perp}\mathbin{\Vert} C_{2x}\}\),\allowbreak{} \(\{C_{2\perp}\mathbin{\Vert} C_{2a}\}\),\allowbreak{} \(\{C_{2\perp}\mathbin{\Vert} C_{2b}\}\)\(\bigr\}\)}{
  \MOOJointRow{\{E\mathbin{\Vert} E\}}{(0,0,1)}{0}{B}{(0,0,0)}{(0,0,0)}
  \MOOJointRow{\{E\mathbin{\Vert} \sigma_{y}\}}{(0,0,-1)}{0}{-B}{(0,0,0)}{(0,0,0)}
}
\MOOJointClass{4}{b}{\(G_{b}=\bigl\{\)\(\{E\mathbin{\Vert} E\}\),\allowbreak{} \(\{E\mathbin{\Vert} \sigma_{y}\}\),\allowbreak{} \(\{\Theta\mathbin{\Vert} C_{2y}\}\),\allowbreak{} \(\{\Theta\mathbin{\Vert} I\}\),\allowbreak{} \(\{C_{2\perp}\Theta\mathbin{\Vert} C_{2z}\}\),\allowbreak{} \(\{C_{2\perp}\Theta\mathbin{\Vert} \sigma_{x}\}\),\allowbreak{} \(\{C_{2\perp}\mathbin{\Vert} C_{2x}\}\),\allowbreak{} \(\{C_{2\perp}\mathbin{\Vert} \sigma_{z}\}\)\(\bigr\}\)}{
  \MOOJointRow{\{E\mathbin{\Vert} E\}}{(0,1,0)}{0}{0}{(0,0,0)}{(0,0,0)}
  \MOOJointRow{\{E\mathbin{\Vert} C_{2z}\}}{(0,-1,0)}{0}{0}{(0,0,0)}{(0,0,0)}
  \MOOJointRow{\{E\mathbin{\Vert} C_{4z}^{+}\}}{(-1,0,0)}{0}{0}{(0,0,0)}{(0,0,0)}
  \MOOJointRow{\{E\mathbin{\Vert} C_{4z}^{-}\}}{(1,0,0)}{0}{0}{(0,0,0)}{(0,0,0)}
}
\MOOJointClass{4}{c}{\(G_{c}=\bigl\{\)\(\{E\mathbin{\Vert} E\}\),\allowbreak{} \(\{E\mathbin{\Vert} \sigma_{db}\}\),\allowbreak{} \(\{\Theta\mathbin{\Vert} C_{2b}\}\),\allowbreak{} \(\{\Theta\mathbin{\Vert} I\}\),\allowbreak{} \(\{C_{2\perp}\Theta\mathbin{\Vert} C_{2z}\}\),\allowbreak{} \(\{C_{2\perp}\Theta\mathbin{\Vert} \sigma_{da}\}\),\allowbreak{} \(\{C_{2\perp}\mathbin{\Vert} C_{2a}\}\),\allowbreak{} \(\{C_{2\perp}\mathbin{\Vert} \sigma_{z}\}\)\(\bigr\}\)}{
  \MOOJointRow{\{E\mathbin{\Vert} E\}}{(1,-1,0)}{0}{0}{(0,0,0)}{(0,0,0)}
  \MOOJointRow{\{E\mathbin{\Vert} C_{2z}\}}{(-1,1,0)}{0}{0}{(0,0,0)}{(0,0,0)}
  \MOOJointRow{\{E\mathbin{\Vert} C_{4z}^{+}\}}{(1,1,0)}{0}{0}{(0,0,0)}{(0,0,0)}
  \MOOJointRow{\{E\mathbin{\Vert} C_{4z}^{-}\}}{(-1,-1,0)}{0}{0}{(0,0,0)}{(0,0,0)}
}
\MOOJointClass{8}{d}{\(G_{d}=\bigl\{\)\(\{E\mathbin{\Vert} E\}\),\allowbreak{} \(\{\Theta\mathbin{\Vert} I\}\),\allowbreak{} \(\{C_{2\perp}\Theta\mathbin{\Vert} C_{2z}\}\),\allowbreak{} \(\{C_{2\perp}\mathbin{\Vert} \sigma_{z}\}\)\(\bigr\}\)}{
  \MOOJointRow{\{E\mathbin{\Vert} E\}}{(n_{x},n_{y},0)}{0}{0}{(0,0,0)}{(0,0,0)}
  \MOOJointRow{\{E\mathbin{\Vert} C_{2z}\}}{(-n_{x},-n_{y},0)}{0}{0}{(0,0,0)}{(0,0,0)}
  \MOOJointRow{\{E\mathbin{\Vert} C_{4z}^{+}\}}{(-n_{y},n_{x},0)}{0}{0}{(0,0,0)}{(0,0,0)}
  \MOOJointRow{\{E\mathbin{\Vert} C_{4z}^{-}\}}{(n_{y},-n_{x},0)}{0}{0}{(0,0,0)}{(0,0,0)}
  \MOOJointRow{\{E\mathbin{\Vert} \sigma_{y}\}}{(-n_{x},n_{y},0)}{0}{0}{(0,0,0)}{(0,0,0)}
  \MOOJointRow{\{E\mathbin{\Vert} \sigma_{x}\}}{(n_{x},-n_{y},0)}{0}{0}{(0,0,0)}{(0,0,0)}
  \MOOJointRow{\{E\mathbin{\Vert} \sigma_{da}\}}{(n_{y},n_{x},0)}{0}{0}{(0,0,0)}{(0,0,0)}
  \MOOJointRow{\{E\mathbin{\Vert} \sigma_{db}\}}{(-n_{y},-n_{x},0)}{0}{0}{(0,0,0)}{(0,0,0)}
}
\MOOJointClass{8}{e}{\(G_{e}=\bigl\{\)\(\{E\mathbin{\Vert} E\}\),\allowbreak{} \(\{\Theta\mathbin{\Vert} I\}\),\allowbreak{} \(\{C_{2\perp}\Theta\mathbin{\Vert} \sigma_{y}\}\),\allowbreak{} \(\{C_{2\perp}\mathbin{\Vert} C_{2y}\}\)\(\bigr\}\)}{
  \MOOJointRow{\{E\mathbin{\Vert} E\}}{(n_{x},0,n_{z})}{0}{B}{(0,0,0)}{(0,0,0)}
  \MOOJointRow{\{E\mathbin{\Vert} C_{2z}\}}{(-n_{x},0,n_{z})}{0}{B}{(0,0,0)}{(0,0,0)}
  \MOOJointRow{\{E\mathbin{\Vert} C_{4z}^{+}\}}{(0,n_{x},n_{z})}{0}{B}{(0,0,0)}{(0,0,0)}
  \MOOJointRow{\{E\mathbin{\Vert} C_{4z}^{-}\}}{(0,-n_{x},n_{z})}{0}{B}{(0,0,0)}{(0,0,0)}
  \MOOJointRow{\{E\mathbin{\Vert} \sigma_{y}\}}{(-n_{x},0,-n_{z})}{0}{-B}{(0,0,0)}{(0,0,0)}
  \MOOJointRow{\{E\mathbin{\Vert} \sigma_{x}\}}{(n_{x},0,-n_{z})}{0}{-B}{(0,0,0)}{(0,0,0)}
  \MOOJointRow{\{E\mathbin{\Vert} \sigma_{da}\}}{(0,n_{x},-n_{z})}{0}{-B}{(0,0,0)}{(0,0,0)}
  \MOOJointRow{\{E\mathbin{\Vert} \sigma_{db}\}}{(0,-n_{x},-n_{z})}{0}{-B}{(0,0,0)}{(0,0,0)}
}
\MOOJointClass{8}{f}{\(G_{f}=\bigl\{\)\(\{E\mathbin{\Vert} E\}\),\allowbreak{} \(\{\Theta\mathbin{\Vert} I\}\),\allowbreak{} \(\{C_{2\perp}\Theta\mathbin{\Vert} \sigma_{db}\}\),\allowbreak{} \(\{C_{2\perp}\mathbin{\Vert} C_{2b}\}\)\(\bigr\}\)}{
  \MOOJointRow{\{E\mathbin{\Vert} E\}}{(n_{x},n_{x},n_{z})}{0}{B}{(0,0,0)}{(0,0,0)}
  \MOOJointRow{\{E\mathbin{\Vert} C_{2z}\}}{(-n_{x},-n_{x},n_{z})}{0}{B}{(0,0,0)}{(0,0,0)}
  \MOOJointRow{\{E\mathbin{\Vert} C_{4z}^{+}\}}{(-n_{x},n_{x},n_{z})}{0}{B}{(0,0,0)}{(0,0,0)}
  \MOOJointRow{\{E\mathbin{\Vert} C_{4z}^{-}\}}{(n_{x},-n_{x},n_{z})}{0}{B}{(0,0,0)}{(0,0,0)}
  \MOOJointRow{\{E\mathbin{\Vert} \sigma_{y}\}}{(-n_{x},n_{x},-n_{z})}{0}{-B}{(0,0,0)}{(0,0,0)}
  \MOOJointRow{\{E\mathbin{\Vert} \sigma_{x}\}}{(n_{x},-n_{x},-n_{z})}{0}{-B}{(0,0,0)}{(0,0,0)}
  \MOOJointRow{\{E\mathbin{\Vert} \sigma_{da}\}}{(n_{x},n_{x},-n_{z})}{0}{-B}{(0,0,0)}{(0,0,0)}
  \MOOJointRow{\{E\mathbin{\Vert} \sigma_{db}\}}{(-n_{x},-n_{x},-n_{z})}{0}{-B}{(0,0,0)}{(0,0,0)}
}
\MOOJointClass{16}{g}{\(G_{g}=\bigl\{\)\(\{E\mathbin{\Vert} E\}\),\allowbreak{} \(\{\Theta\mathbin{\Vert} I\}\)\(\bigr\}\)}{
  \MOOJointRow{\{E\mathbin{\Vert} E\}}{(n_{x},n_{y},n_{z})}{0}{B}{(0,0,0)}{(0,0,0)}
  \MOOJointRow{\{E\mathbin{\Vert} C_{2z}\}}{(-n_{x},-n_{y},n_{z})}{0}{B}{(0,0,0)}{(0,0,0)}
  \MOOJointRow{\{E\mathbin{\Vert} C_{4z}^{+}\}}{(-n_{y},n_{x},n_{z})}{0}{B}{(0,0,0)}{(0,0,0)}
  \MOOJointRow{\{E\mathbin{\Vert} C_{4z}^{-}\}}{(n_{y},-n_{x},n_{z})}{0}{B}{(0,0,0)}{(0,0,0)}
  \MOOJointRow{\{E\mathbin{\Vert} \sigma_{y}\}}{(-n_{x},n_{y},-n_{z})}{0}{-B}{(0,0,0)}{(0,0,0)}
  \MOOJointRow{\{E\mathbin{\Vert} \sigma_{x}\}}{(n_{x},-n_{y},-n_{z})}{0}{-B}{(0,0,0)}{(0,0,0)}
  \MOOJointRow{\{E\mathbin{\Vert} \sigma_{da}\}}{(n_{y},n_{x},-n_{z})}{0}{-B}{(0,0,0)}{(0,0,0)}
  \MOOJointRow{\{E\mathbin{\Vert} \sigma_{db}\}}{(-n_{y},-n_{x},-n_{z})}{0}{-B}{(0,0,0)}{(0,0,0)}
  \MOOJointRow{\{C_{2\perp}\Theta\mathbin{\Vert} E\}}{(-n_{x},-n_{y},-n_{z})}{0}{-B}{(0,0,0)}{(0,0,0)}
  \MOOJointRow{\{C_{2\perp}\Theta\mathbin{\Vert} C_{2z}\}}{(n_{x},n_{y},-n_{z})}{0}{-B}{(0,0,0)}{(0,0,0)}
  \MOOJointRow{\{C_{2\perp}\Theta\mathbin{\Vert} C_{4z}^{+}\}}{(n_{y},-n_{x},-n_{z})}{0}{-B}{(0,0,0)}{(0,0,0)}
  \MOOJointRow{\{C_{2\perp}\Theta\mathbin{\Vert} C_{4z}^{-}\}}{(-n_{y},n_{x},-n_{z})}{0}{-B}{(0,0,0)}{(0,0,0)}
  \MOOJointRow{\{C_{2\perp}\Theta\mathbin{\Vert} \sigma_{y}\}}{(n_{x},-n_{y},n_{z})}{0}{B}{(0,0,0)}{(0,0,0)}
  \MOOJointRow{\{C_{2\perp}\Theta\mathbin{\Vert} \sigma_{x}\}}{(-n_{x},n_{y},n_{z})}{0}{B}{(0,0,0)}{(0,0,0)}
  \MOOJointRow{\{C_{2\perp}\Theta\mathbin{\Vert} \sigma_{da}\}}{(-n_{y},-n_{x},n_{z})}{0}{B}{(0,0,0)}{(0,0,0)}
  \MOOJointRow{\{C_{2\perp}\Theta\mathbin{\Vert} \sigma_{db}\}}{(n_{y},n_{x},n_{z})}{0}{B}{(0,0,0)}{(0,0,0)}
}
\MOOJointEndTable

\MOOJointTable{Wyckoff MOOs and tensorial forms for \mbox{\texttt{123.1.2.4.L}}, \mbox{\texttt{124.1.2.4.L}}, \mbox{\texttt{125.1.2.4.L}}, \mbox{\texttt{126.1.2.4.L}}, \mbox{\texttt{127.1.2.4.L}}, \mbox{\texttt{128.1.2.4.L}}, \mbox{\texttt{129.1.2.4.L}}, \mbox{\texttt{130.1.2.4.L}}, \mbox{\texttt{131.1.2.4.L}}, \mbox{\texttt{132.1.2.4.L}}, \mbox{\texttt{133.1.2.4.L}}, \mbox{\texttt{134.1.2.4.L}}, \mbox{\texttt{135.1.2.4.L}}, \mbox{\texttt{136.1.2.4.L}}, \mbox{\texttt{137.1.2.4.L}}, \mbox{\texttt{138.1.2.4.L}}, \mbox{\texttt{139.1.2.4.L}}, \mbox{\texttt{140.1.2.4.L}}, \mbox{\texttt{141.1.2.4.L}}, \mbox{\texttt{142.1.2.4.L}}}{tab:magnetic-orientation-076,tab:moo-responses-076}
\MOOJointClass{2}{a}{\(G_{a}=\bigl\{\)\(\{E\mathbin{\Vert} E\}\),\allowbreak{} \(\{E\mathbin{\Vert} C_{2z}\}\),\allowbreak{} \(\{E\mathbin{\Vert} C_{4z}^{+}\}\),\allowbreak{} \(\{E\mathbin{\Vert} C_{4z}^{-}\}\),\allowbreak{} \(\{\Theta\mathbin{\Vert} I\}\),\allowbreak{} \(\{\Theta\mathbin{\Vert} \sigma_{z}\}\),\allowbreak{} \(\{\Theta\mathbin{\Vert} S_{4z}^{-}\}\),\allowbreak{} \(\{\Theta\mathbin{\Vert} S_{4z}^{+}\}\),\allowbreak{} \(\{C_{2\perp}\Theta\mathbin{\Vert} C_{2y}\}\),\allowbreak{} \(\{C_{2\perp}\Theta\mathbin{\Vert} C_{2x}\}\),\allowbreak{} \(\{C_{2\perp}\Theta\mathbin{\Vert} C_{2a}\}\),\allowbreak{} \(\{C_{2\perp}\Theta\mathbin{\Vert} C_{2b}\}\),\allowbreak{} \(\{C_{2\perp}\mathbin{\Vert} \sigma_{y}\}\),\allowbreak{} \(\{C_{2\perp}\mathbin{\Vert} \sigma_{x}\}\),\allowbreak{} \(\{C_{2\perp}\mathbin{\Vert} \sigma_{da}\}\),\allowbreak{} \(\{C_{2\perp}\mathbin{\Vert} \sigma_{db}\}\)\(\bigr\}\)}{
  \MOOJointRow{\{E\mathbin{\Vert} E\}}{(0,0,1)}{0}{0}{(0,0,0)}{(0,0,0)}
  \MOOJointRow{\{E\mathbin{\Vert} C_{2y}\}}{(0,0,-1)}{0}{0}{(0,0,0)}{(0,0,0)}
}
\MOOJointClass{4}{b}{\(G_{b}=\bigl\{\)\(\{E\mathbin{\Vert} E\}\),\allowbreak{} \(\{E\mathbin{\Vert} C_{2y}\}\),\allowbreak{} \(\{\Theta\mathbin{\Vert} I\}\),\allowbreak{} \(\{\Theta\mathbin{\Vert} \sigma_{y}\}\),\allowbreak{} \(\{C_{2\perp}\Theta\mathbin{\Vert} C_{2z}\}\),\allowbreak{} \(\{C_{2\perp}\Theta\mathbin{\Vert} C_{2x}\}\),\allowbreak{} \(\{C_{2\perp}\mathbin{\Vert} \sigma_{z}\}\),\allowbreak{} \(\{C_{2\perp}\mathbin{\Vert} \sigma_{x}\}\)\(\bigr\}\)}{
  \MOOJointRow{\{E\mathbin{\Vert} E\}}{(0,1,0)}{0}{0}{(0,0,0)}{(0,0,0)}
  \MOOJointRow{\{E\mathbin{\Vert} C_{2z}\}}{(0,-1,0)}{0}{0}{(0,0,0)}{(0,0,0)}
  \MOOJointRow{\{E\mathbin{\Vert} C_{4z}^{+}\}}{(-1,0,0)}{0}{0}{(0,0,0)}{(0,0,0)}
  \MOOJointRow{\{E\mathbin{\Vert} C_{4z}^{-}\}}{(1,0,0)}{0}{0}{(0,0,0)}{(0,0,0)}
}
\MOOJointClass{4}{c}{\(G_{c}=\bigl\{\)\(\{E\mathbin{\Vert} E\}\),\allowbreak{} \(\{E\mathbin{\Vert} C_{2b}\}\),\allowbreak{} \(\{\Theta\mathbin{\Vert} I\}\),\allowbreak{} \(\{\Theta\mathbin{\Vert} \sigma_{db}\}\),\allowbreak{} \(\{C_{2\perp}\Theta\mathbin{\Vert} C_{2z}\}\),\allowbreak{} \(\{C_{2\perp}\Theta\mathbin{\Vert} C_{2a}\}\),\allowbreak{} \(\{C_{2\perp}\mathbin{\Vert} \sigma_{z}\}\),\allowbreak{} \(\{C_{2\perp}\mathbin{\Vert} \sigma_{da}\}\)\(\bigr\}\)}{
  \MOOJointRow{\{E\mathbin{\Vert} E\}}{(1,-1,0)}{0}{0}{(0,0,0)}{(0,0,0)}
  \MOOJointRow{\{E\mathbin{\Vert} C_{2z}\}}{(-1,1,0)}{0}{0}{(0,0,0)}{(0,0,0)}
  \MOOJointRow{\{E\mathbin{\Vert} C_{4z}^{+}\}}{(1,1,0)}{0}{0}{(0,0,0)}{(0,0,0)}
  \MOOJointRow{\{E\mathbin{\Vert} C_{4z}^{-}\}}{(-1,-1,0)}{0}{0}{(0,0,0)}{(0,0,0)}
}
\MOOJointClass{8}{d}{\(G_{d}=\bigl\{\)\(\{E\mathbin{\Vert} E\}\),\allowbreak{} \(\{\Theta\mathbin{\Vert} I\}\),\allowbreak{} \(\{C_{2\perp}\Theta\mathbin{\Vert} C_{2z}\}\),\allowbreak{} \(\{C_{2\perp}\mathbin{\Vert} \sigma_{z}\}\)\(\bigr\}\)}{
  \MOOJointRow{\{E\mathbin{\Vert} E\}}{(n_{x},n_{y},0)}{0}{0}{(0,0,0)}{(0,0,0)}
  \MOOJointRow{\{E\mathbin{\Vert} C_{2z}\}}{(-n_{x},-n_{y},0)}{0}{0}{(0,0,0)}{(0,0,0)}
  \MOOJointRow{\{E\mathbin{\Vert} C_{4z}^{+}\}}{(-n_{y},n_{x},0)}{0}{0}{(0,0,0)}{(0,0,0)}
  \MOOJointRow{\{E\mathbin{\Vert} C_{4z}^{-}\}}{(n_{y},-n_{x},0)}{0}{0}{(0,0,0)}{(0,0,0)}
  \MOOJointRow{\{E\mathbin{\Vert} C_{2y}\}}{(-n_{x},n_{y},0)}{0}{0}{(0,0,0)}{(0,0,0)}
  \MOOJointRow{\{E\mathbin{\Vert} C_{2x}\}}{(n_{x},-n_{y},0)}{0}{0}{(0,0,0)}{(0,0,0)}
  \MOOJointRow{\{E\mathbin{\Vert} C_{2a}\}}{(n_{y},n_{x},0)}{0}{0}{(0,0,0)}{(0,0,0)}
  \MOOJointRow{\{E\mathbin{\Vert} C_{2b}\}}{(-n_{y},-n_{x},0)}{0}{0}{(0,0,0)}{(0,0,0)}
}
\MOOJointClass{8}{e}{\(G_{e}=\bigl\{\)\(\{E\mathbin{\Vert} E\}\),\allowbreak{} \(\{\Theta\mathbin{\Vert} I\}\),\allowbreak{} \(\{C_{2\perp}\Theta\mathbin{\Vert} C_{2y}\}\),\allowbreak{} \(\{C_{2\perp}\mathbin{\Vert} \sigma_{y}\}\)\(\bigr\}\)}{
  \MOOJointRow{\{E\mathbin{\Vert} E\}}{(n_{x},0,n_{z})}{0}{0}{(0,0,0)}{(0,0,0)}
  \MOOJointRow{\{E\mathbin{\Vert} C_{2z}\}}{(-n_{x},0,n_{z})}{0}{0}{(0,0,0)}{(0,0,0)}
  \MOOJointRow{\{E\mathbin{\Vert} C_{4z}^{+}\}}{(0,n_{x},n_{z})}{0}{0}{(0,0,0)}{(0,0,0)}
  \MOOJointRow{\{E\mathbin{\Vert} C_{4z}^{-}\}}{(0,-n_{x},n_{z})}{0}{0}{(0,0,0)}{(0,0,0)}
  \MOOJointRow{\{E\mathbin{\Vert} C_{2y}\}}{(-n_{x},0,-n_{z})}{0}{0}{(0,0,0)}{(0,0,0)}
  \MOOJointRow{\{E\mathbin{\Vert} C_{2x}\}}{(n_{x},0,-n_{z})}{0}{0}{(0,0,0)}{(0,0,0)}
  \MOOJointRow{\{E\mathbin{\Vert} C_{2a}\}}{(0,n_{x},-n_{z})}{0}{0}{(0,0,0)}{(0,0,0)}
  \MOOJointRow{\{E\mathbin{\Vert} C_{2b}\}}{(0,-n_{x},-n_{z})}{0}{0}{(0,0,0)}{(0,0,0)}
}
\MOOJointClass{8}{f}{\(G_{f}=\bigl\{\)\(\{E\mathbin{\Vert} E\}\),\allowbreak{} \(\{\Theta\mathbin{\Vert} I\}\),\allowbreak{} \(\{C_{2\perp}\Theta\mathbin{\Vert} C_{2b}\}\),\allowbreak{} \(\{C_{2\perp}\mathbin{\Vert} \sigma_{db}\}\)\(\bigr\}\)}{
  \MOOJointRow{\{E\mathbin{\Vert} E\}}{(n_{x},n_{x},n_{z})}{0}{0}{(0,0,0)}{(0,0,0)}
  \MOOJointRow{\{E\mathbin{\Vert} C_{2z}\}}{(-n_{x},-n_{x},n_{z})}{0}{0}{(0,0,0)}{(0,0,0)}
  \MOOJointRow{\{E\mathbin{\Vert} C_{4z}^{+}\}}{(-n_{x},n_{x},n_{z})}{0}{0}{(0,0,0)}{(0,0,0)}
  \MOOJointRow{\{E\mathbin{\Vert} C_{4z}^{-}\}}{(n_{x},-n_{x},n_{z})}{0}{0}{(0,0,0)}{(0,0,0)}
  \MOOJointRow{\{E\mathbin{\Vert} C_{2y}\}}{(-n_{x},n_{x},-n_{z})}{0}{0}{(0,0,0)}{(0,0,0)}
  \MOOJointRow{\{E\mathbin{\Vert} C_{2x}\}}{(n_{x},-n_{x},-n_{z})}{0}{0}{(0,0,0)}{(0,0,0)}
  \MOOJointRow{\{E\mathbin{\Vert} C_{2a}\}}{(n_{x},n_{x},-n_{z})}{0}{0}{(0,0,0)}{(0,0,0)}
  \MOOJointRow{\{E\mathbin{\Vert} C_{2b}\}}{(-n_{x},-n_{x},-n_{z})}{0}{0}{(0,0,0)}{(0,0,0)}
}
\MOOJointClass{16}{g}{\(G_{g}=\bigl\{\)\(\{E\mathbin{\Vert} E\}\),\allowbreak{} \(\{\Theta\mathbin{\Vert} I\}\)\(\bigr\}\)}{
  \MOOJointRow{\{E\mathbin{\Vert} E\}}{(n_{x},n_{y},n_{z})}{0}{B}{(0,0,0)}{(0,0,0)}
  \MOOJointRow{\{E\mathbin{\Vert} C_{2z}\}}{(-n_{x},-n_{y},n_{z})}{0}{B}{(0,0,0)}{(0,0,0)}
  \MOOJointRow{\{E\mathbin{\Vert} C_{4z}^{+}\}}{(-n_{y},n_{x},n_{z})}{0}{B}{(0,0,0)}{(0,0,0)}
  \MOOJointRow{\{E\mathbin{\Vert} C_{4z}^{-}\}}{(n_{y},-n_{x},n_{z})}{0}{B}{(0,0,0)}{(0,0,0)}
  \MOOJointRow{\{E\mathbin{\Vert} C_{2y}\}}{(-n_{x},n_{y},-n_{z})}{0}{B}{(0,0,0)}{(0,0,0)}
  \MOOJointRow{\{E\mathbin{\Vert} C_{2x}\}}{(n_{x},-n_{y},-n_{z})}{0}{B}{(0,0,0)}{(0,0,0)}
  \MOOJointRow{\{E\mathbin{\Vert} C_{2a}\}}{(n_{y},n_{x},-n_{z})}{0}{B}{(0,0,0)}{(0,0,0)}
  \MOOJointRow{\{E\mathbin{\Vert} C_{2b}\}}{(-n_{y},-n_{x},-n_{z})}{0}{B}{(0,0,0)}{(0,0,0)}
  \MOOJointRow{\{C_{2\perp}\Theta\mathbin{\Vert} E\}}{(-n_{x},-n_{y},-n_{z})}{0}{-B}{(0,0,0)}{(0,0,0)}
  \MOOJointRow{\{C_{2\perp}\Theta\mathbin{\Vert} C_{2z}\}}{(n_{x},n_{y},-n_{z})}{0}{-B}{(0,0,0)}{(0,0,0)}
  \MOOJointRow{\{C_{2\perp}\Theta\mathbin{\Vert} C_{4z}^{+}\}}{(n_{y},-n_{x},-n_{z})}{0}{-B}{(0,0,0)}{(0,0,0)}
  \MOOJointRow{\{C_{2\perp}\Theta\mathbin{\Vert} C_{4z}^{-}\}}{(-n_{y},n_{x},-n_{z})}{0}{-B}{(0,0,0)}{(0,0,0)}
  \MOOJointRow{\{C_{2\perp}\Theta\mathbin{\Vert} C_{2y}\}}{(n_{x},-n_{y},n_{z})}{0}{-B}{(0,0,0)}{(0,0,0)}
  \MOOJointRow{\{C_{2\perp}\Theta\mathbin{\Vert} C_{2x}\}}{(-n_{x},n_{y},n_{z})}{0}{-B}{(0,0,0)}{(0,0,0)}
  \MOOJointRow{\{C_{2\perp}\Theta\mathbin{\Vert} C_{2a}\}}{(-n_{y},-n_{x},n_{z})}{0}{-B}{(0,0,0)}{(0,0,0)}
  \MOOJointRow{\{C_{2\perp}\Theta\mathbin{\Vert} C_{2b}\}}{(n_{y},n_{x},n_{z})}{0}{-B}{(0,0,0)}{(0,0,0)}
}
\MOOJointEndTable

\MOOJointTable{Wyckoff MOOs and tensorial forms for \mbox{\texttt{123.1.2.5.L}}, \mbox{\texttt{124.1.2.5.L}}, \mbox{\texttt{125.1.2.5.L}}, \mbox{\texttt{126.1.2.5.L}}, \mbox{\texttt{127.1.2.5.L}}, \mbox{\texttt{128.1.2.5.L}}, \mbox{\texttt{129.1.2.5.L}}, \mbox{\texttt{130.1.2.5.L}}, \mbox{\texttt{131.1.2.5.L}}, \mbox{\texttt{132.1.2.5.L}}, \mbox{\texttt{133.1.2.5.L}}, \mbox{\texttt{134.1.2.5.L}}, \mbox{\texttt{135.1.2.5.L}}, \mbox{\texttt{136.1.2.5.L}}, \mbox{\texttt{137.1.2.5.L}}, \mbox{\texttt{138.1.2.5.L}}, \mbox{\texttt{139.1.2.5.L}}, \mbox{\texttt{140.1.2.5.L}}, \mbox{\texttt{141.1.2.5.L}}, \mbox{\texttt{142.1.2.5.L}}}{tab:magnetic-orientation-077,tab:moo-responses-077}
\MOOJointClass{2}{a}{\(G_{a}=\bigl\{\)\(\{E\mathbin{\Vert} E\}\),\allowbreak{} \(\{E\mathbin{\Vert} C_{2z}\}\),\allowbreak{} \(\{E\mathbin{\Vert} C_{4z}^{+}\}\),\allowbreak{} \(\{E\mathbin{\Vert} C_{4z}^{-}\}\),\allowbreak{} \(\{E\mathbin{\Vert} I\}\),\allowbreak{} \(\{E\mathbin{\Vert} \sigma_{z}\}\),\allowbreak{} \(\{E\mathbin{\Vert} S_{4z}^{-}\}\),\allowbreak{} \(\{E\mathbin{\Vert} S_{4z}^{+}\}\),\allowbreak{} \(\{C_{2\perp}\mathbin{\Vert} C_{2y}\}\),\allowbreak{} \(\{C_{2\perp}\mathbin{\Vert} C_{2x}\}\),\allowbreak{} \(\{C_{2\perp}\mathbin{\Vert} C_{2a}\}\),\allowbreak{} \(\{C_{2\perp}\mathbin{\Vert} C_{2b}\}\),\allowbreak{} \(\{C_{2\perp}\mathbin{\Vert} \sigma_{y}\}\),\allowbreak{} \(\{C_{2\perp}\mathbin{\Vert} \sigma_{x}\}\),\allowbreak{} \(\{C_{2\perp}\mathbin{\Vert} \sigma_{da}\}\),\allowbreak{} \(\{C_{2\perp}\mathbin{\Vert} \sigma_{db}\}\)\(\bigr\}\)}{
  \MOOJointRow{\{E\mathbin{\Vert} E\}}{(0,0,1)}{0}{0}{(0,0,0)}{(0,0,0)}
  \MOOJointRow{\{\Theta\mathbin{\Vert} C_{2y}\}}{(0,0,-1)}{0}{0}{(0,0,0)}{(0,0,0)}
}
\MOOJointClass{4}{b}{\(G_{b}=\bigl\{\)\(\{E\mathbin{\Vert} E\}\),\allowbreak{} \(\{E\mathbin{\Vert} I\}\),\allowbreak{} \(\{\Theta\mathbin{\Vert} C_{2y}\}\),\allowbreak{} \(\{\Theta\mathbin{\Vert} \sigma_{y}\}\),\allowbreak{} \(\{C_{2\perp}\Theta\mathbin{\Vert} C_{2z}\}\),\allowbreak{} \(\{C_{2\perp}\Theta\mathbin{\Vert} \sigma_{z}\}\),\allowbreak{} \(\{C_{2\perp}\mathbin{\Vert} C_{2x}\}\),\allowbreak{} \(\{C_{2\perp}\mathbin{\Vert} \sigma_{x}\}\)\(\bigr\}\)}{
  \MOOJointRow{\{E\mathbin{\Vert} E\}}{(0,1,0)}{0}{0}{(0,0,0)}{(M_{1},0,0)}
  \MOOJointRow{\{E\mathbin{\Vert} C_{2z}\}}{(0,-1,0)}{0}{0}{(0,0,0)}{(-M_{1},0,0)}
  \MOOJointRow{\{E\mathbin{\Vert} C_{4z}^{+}\}}{(-1,0,0)}{0}{0}{(0,0,0)}{(0,M_{1},0)}
  \MOOJointRow{\{E\mathbin{\Vert} C_{4z}^{-}\}}{(1,0,0)}{0}{0}{(0,0,0)}{(0,-M_{1},0)}
}
\MOOJointClass{4}{c}{\(G_{c}=\bigl\{\)\(\{E\mathbin{\Vert} E\}\),\allowbreak{} \(\{E\mathbin{\Vert} I\}\),\allowbreak{} \(\{\Theta\mathbin{\Vert} C_{2b}\}\),\allowbreak{} \(\{\Theta\mathbin{\Vert} \sigma_{db}\}\),\allowbreak{} \(\{C_{2\perp}\Theta\mathbin{\Vert} C_{2z}\}\),\allowbreak{} \(\{C_{2\perp}\Theta\mathbin{\Vert} \sigma_{z}\}\),\allowbreak{} \(\{C_{2\perp}\mathbin{\Vert} C_{2a}\}\),\allowbreak{} \(\{C_{2\perp}\mathbin{\Vert} \sigma_{da}\}\)\(\bigr\}\)}{
  \MOOJointRow{\{E\mathbin{\Vert} E\}}{(1,-1,0)}{0}{0}{(0,0,0)}{(M_{1},M_{1},0)}
  \MOOJointRow{\{E\mathbin{\Vert} C_{2z}\}}{(-1,1,0)}{0}{0}{(0,0,0)}{(-M_{1},-M_{1},0)}
  \MOOJointRow{\{E\mathbin{\Vert} C_{4z}^{+}\}}{(1,1,0)}{0}{0}{(0,0,0)}{(-M_{1},M_{1},0)}
  \MOOJointRow{\{E\mathbin{\Vert} C_{4z}^{-}\}}{(-1,-1,0)}{0}{0}{(0,0,0)}{(M_{1},-M_{1},0)}
}
\MOOJointClass{8}{d}{\(G_{d}=\bigl\{\)\(\{E\mathbin{\Vert} E\}\),\allowbreak{} \(\{E\mathbin{\Vert} I\}\),\allowbreak{} \(\{C_{2\perp}\Theta\mathbin{\Vert} C_{2z}\}\),\allowbreak{} \(\{C_{2\perp}\Theta\mathbin{\Vert} \sigma_{z}\}\)\(\bigr\}\)}{
  \MOOJointRow{\{E\mathbin{\Vert} E\}}{(n_{x},n_{y},0)}{0}{0}{(0,0,0)}{(M_{2},M_{1},0)}
  \MOOJointRow{\{E\mathbin{\Vert} C_{2z}\}}{(-n_{x},-n_{y},0)}{0}{0}{(0,0,0)}{(-M_{2},-M_{1},0)}
  \MOOJointRow{\{E\mathbin{\Vert} C_{4z}^{+}\}}{(-n_{y},n_{x},0)}{0}{0}{(0,0,0)}{(-M_{1},M_{2},0)}
  \MOOJointRow{\{E\mathbin{\Vert} C_{4z}^{-}\}}{(n_{y},-n_{x},0)}{0}{0}{(0,0,0)}{(M_{1},-M_{2},0)}
  \MOOJointRow{\{\Theta\mathbin{\Vert} C_{2y}\}}{(-n_{x},n_{y},0)}{0}{0}{(0,0,0)}{(M_{2},-M_{1},0)}
  \MOOJointRow{\{\Theta\mathbin{\Vert} C_{2x}\}}{(n_{x},-n_{y},0)}{0}{0}{(0,0,0)}{(-M_{2},M_{1},0)}
  \MOOJointRow{\{\Theta\mathbin{\Vert} C_{2a}\}}{(n_{y},n_{x},0)}{0}{0}{(0,0,0)}{(-M_{1},-M_{2},0)}
  \MOOJointRow{\{\Theta\mathbin{\Vert} C_{2b}\}}{(-n_{y},-n_{x},0)}{0}{0}{(0,0,0)}{(M_{1},M_{2},0)}
}
\MOOJointClass{8}{e}{\(G_{e}=\bigl\{\)\(\{E\mathbin{\Vert} E\}\),\allowbreak{} \(\{E\mathbin{\Vert} I\}\),\allowbreak{} \(\{C_{2\perp}\mathbin{\Vert} C_{2y}\}\),\allowbreak{} \(\{C_{2\perp}\mathbin{\Vert} \sigma_{y}\}\)\(\bigr\}\)}{
  \MOOJointRow{\{E\mathbin{\Vert} E\}}{(n_{x},0,n_{z})}{0}{0}{(0,0,0)}{(0,M_{1},0)}
  \MOOJointRow{\{E\mathbin{\Vert} C_{2z}\}}{(-n_{x},0,n_{z})}{0}{0}{(0,0,0)}{(0,-M_{1},0)}
  \MOOJointRow{\{E\mathbin{\Vert} C_{4z}^{+}\}}{(0,n_{x},n_{z})}{0}{0}{(0,0,0)}{(-M_{1},0,0)}
  \MOOJointRow{\{E\mathbin{\Vert} C_{4z}^{-}\}}{(0,-n_{x},n_{z})}{0}{0}{(0,0,0)}{(M_{1},0,0)}
  \MOOJointRow{\{\Theta\mathbin{\Vert} C_{2y}\}}{(-n_{x},0,-n_{z})}{0}{0}{(0,0,0)}{(0,-M_{1},0)}
  \MOOJointRow{\{\Theta\mathbin{\Vert} C_{2x}\}}{(n_{x},0,-n_{z})}{0}{0}{(0,0,0)}{(0,M_{1},0)}
  \MOOJointRow{\{\Theta\mathbin{\Vert} C_{2a}\}}{(0,n_{x},-n_{z})}{0}{0}{(0,0,0)}{(-M_{1},0,0)}
  \MOOJointRow{\{\Theta\mathbin{\Vert} C_{2b}\}}{(0,-n_{x},-n_{z})}{0}{0}{(0,0,0)}{(M_{1},0,0)}
}
\MOOJointClass{8}{f}{\(G_{f}=\bigl\{\)\(\{E\mathbin{\Vert} E\}\),\allowbreak{} \(\{E\mathbin{\Vert} I\}\),\allowbreak{} \(\{C_{2\perp}\mathbin{\Vert} C_{2b}\}\),\allowbreak{} \(\{C_{2\perp}\mathbin{\Vert} \sigma_{db}\}\)\(\bigr\}\)}{
  \MOOJointRow{\{E\mathbin{\Vert} E\}}{(n_{x},n_{x},n_{z})}{0}{0}{(0,0,0)}{(-M_{1},M_{1},0)}
  \MOOJointRow{\{E\mathbin{\Vert} C_{2z}\}}{(-n_{x},-n_{x},n_{z})}{0}{0}{(0,0,0)}{(M_{1},-M_{1},0)}
  \MOOJointRow{\{E\mathbin{\Vert} C_{4z}^{+}\}}{(-n_{x},n_{x},n_{z})}{0}{0}{(0,0,0)}{(-M_{1},-M_{1},0)}
  \MOOJointRow{\{E\mathbin{\Vert} C_{4z}^{-}\}}{(n_{x},-n_{x},n_{z})}{0}{0}{(0,0,0)}{(M_{1},M_{1},0)}
  \MOOJointRow{\{\Theta\mathbin{\Vert} C_{2y}\}}{(-n_{x},n_{x},-n_{z})}{0}{0}{(0,0,0)}{(-M_{1},-M_{1},0)}
  \MOOJointRow{\{\Theta\mathbin{\Vert} C_{2x}\}}{(n_{x},-n_{x},-n_{z})}{0}{0}{(0,0,0)}{(M_{1},M_{1},0)}
  \MOOJointRow{\{\Theta\mathbin{\Vert} C_{2a}\}}{(n_{x},n_{x},-n_{z})}{0}{0}{(0,0,0)}{(-M_{1},M_{1},0)}
  \MOOJointRow{\{\Theta\mathbin{\Vert} C_{2b}\}}{(-n_{x},-n_{x},-n_{z})}{0}{0}{(0,0,0)}{(M_{1},-M_{1},0)}
}
\MOOJointClass{16}{g}{\(G_{g}=\bigl\{\)\(\{E\mathbin{\Vert} E\}\),\allowbreak{} \(\{E\mathbin{\Vert} I\}\)\(\bigr\}\)}{
  \MOOJointRow{\{E\mathbin{\Vert} E\}}{(n_{x},n_{y},n_{z})}{0}{0}{(0,0,0)}{(M_{3},M_{2},M_{1})}
  \MOOJointRow{\{E\mathbin{\Vert} C_{2z}\}}{(-n_{x},-n_{y},n_{z})}{0}{0}{(0,0,0)}{(-M_{3},-M_{2},M_{1})}
  \MOOJointRow{\{E\mathbin{\Vert} C_{4z}^{+}\}}{(-n_{y},n_{x},n_{z})}{0}{0}{(0,0,0)}{(-M_{2},M_{3},M_{1})}
  \MOOJointRow{\{E\mathbin{\Vert} C_{4z}^{-}\}}{(n_{y},-n_{x},n_{z})}{0}{0}{(0,0,0)}{(M_{2},-M_{3},M_{1})}
  \MOOJointRow{\{\Theta\mathbin{\Vert} C_{2y}\}}{(-n_{x},n_{y},-n_{z})}{0}{0}{(0,0,0)}{(M_{3},-M_{2},M_{1})}
  \MOOJointRow{\{\Theta\mathbin{\Vert} C_{2x}\}}{(n_{x},-n_{y},-n_{z})}{0}{0}{(0,0,0)}{(-M_{3},M_{2},M_{1})}
  \MOOJointRow{\{\Theta\mathbin{\Vert} C_{2a}\}}{(n_{y},n_{x},-n_{z})}{0}{0}{(0,0,0)}{(-M_{2},-M_{3},M_{1})}
  \MOOJointRow{\{\Theta\mathbin{\Vert} C_{2b}\}}{(-n_{y},-n_{x},-n_{z})}{0}{0}{(0,0,0)}{(M_{2},M_{3},M_{1})}
  \MOOJointRow{\{C_{2\perp}\Theta\mathbin{\Vert} E\}}{(-n_{x},-n_{y},-n_{z})}{0}{0}{(0,0,0)}{(-M_{3},-M_{2},-M_{1})}
  \MOOJointRow{\{C_{2\perp}\Theta\mathbin{\Vert} C_{2z}\}}{(n_{x},n_{y},-n_{z})}{0}{0}{(0,0,0)}{(M_{3},M_{2},-M_{1})}
  \MOOJointRow{\{C_{2\perp}\Theta\mathbin{\Vert} C_{4z}^{+}\}}{(n_{y},-n_{x},-n_{z})}{0}{0}{(0,0,0)}{(M_{2},-M_{3},-M_{1})}
  \MOOJointRow{\{C_{2\perp}\Theta\mathbin{\Vert} C_{4z}^{-}\}}{(-n_{y},n_{x},-n_{z})}{0}{0}{(0,0,0)}{(-M_{2},M_{3},-M_{1})}
  \MOOJointRow{\{C_{2\perp}\mathbin{\Vert} C_{2y}\}}{(n_{x},-n_{y},n_{z})}{0}{0}{(0,0,0)}{(-M_{3},M_{2},-M_{1})}
  \MOOJointRow{\{C_{2\perp}\mathbin{\Vert} C_{2x}\}}{(-n_{x},n_{y},n_{z})}{0}{0}{(0,0,0)}{(M_{3},-M_{2},-M_{1})}
  \MOOJointRow{\{C_{2\perp}\mathbin{\Vert} C_{2a}\}}{(-n_{y},-n_{x},n_{z})}{0}{0}{(0,0,0)}{(M_{2},M_{3},-M_{1})}
  \MOOJointRow{\{C_{2\perp}\mathbin{\Vert} C_{2b}\}}{(n_{y},n_{x},n_{z})}{0}{0}{(0,0,0)}{(-M_{2},-M_{3},-M_{1})}
}
\MOOJointEndTable

\MOOJointTable{Wyckoff MOOs and tensorial forms for \mbox{\texttt{123.1.2.6.L}}, \mbox{\texttt{124.1.2.6.L}}, \mbox{\texttt{125.1.2.6.L}}, \mbox{\texttt{126.1.2.6.L}}, \mbox{\texttt{127.1.2.6.L}}, \mbox{\texttt{128.1.2.6.L}}, \mbox{\texttt{129.1.2.6.L}}, \mbox{\texttt{130.1.2.6.L}}, \mbox{\texttt{131.1.2.6.L}}, \mbox{\texttt{132.1.2.6.L}}, \mbox{\texttt{133.1.2.6.L}}, \mbox{\texttt{134.1.2.6.L}}, \mbox{\texttt{135.1.2.6.L}}, \mbox{\texttt{136.1.2.6.L}}, \mbox{\texttt{137.1.2.6.L}}, \mbox{\texttt{138.1.2.6.L}}, \mbox{\texttt{139.1.2.7.L}}, \mbox{\texttt{140.1.2.7.L}}, \mbox{\texttt{141.1.2.7.L}}, \mbox{\texttt{142.1.2.7.L}}}{tab:magnetic-orientation-078,tab:moo-responses-078}
\MOOJointClass{2}{a}{\(G_{a}=\bigl\{\)\(\{E\mathbin{\Vert} E\}\),\allowbreak{} \(\{E\mathbin{\Vert} C_{2z}\}\),\allowbreak{} \(\{E\mathbin{\Vert} I\}\),\allowbreak{} \(\{E\mathbin{\Vert} \sigma_{z}\}\),\allowbreak{} \(\{\Theta\mathbin{\Vert} C_{4z}^{+}\}\),\allowbreak{} \(\{\Theta\mathbin{\Vert} C_{4z}^{-}\}\),\allowbreak{} \(\{\Theta\mathbin{\Vert} S_{4z}^{-}\}\),\allowbreak{} \(\{\Theta\mathbin{\Vert} S_{4z}^{+}\}\),\allowbreak{} \(\{C_{2\perp}\Theta\mathbin{\Vert} C_{2a}\}\),\allowbreak{} \(\{C_{2\perp}\Theta\mathbin{\Vert} C_{2b}\}\),\allowbreak{} \(\{C_{2\perp}\Theta\mathbin{\Vert} \sigma_{da}\}\),\allowbreak{} \(\{C_{2\perp}\Theta\mathbin{\Vert} \sigma_{db}\}\),\allowbreak{} \(\{C_{2\perp}\mathbin{\Vert} C_{2y}\}\),\allowbreak{} \(\{C_{2\perp}\mathbin{\Vert} C_{2x}\}\),\allowbreak{} \(\{C_{2\perp}\mathbin{\Vert} \sigma_{y}\}\),\allowbreak{} \(\{C_{2\perp}\mathbin{\Vert} \sigma_{x}\}\)\(\bigr\}\)}{
  \MOOJointRow{\{E\mathbin{\Vert} E\}}{(0,0,1)}{0}{0}{(0,0,0)}{(0,0,0)}
  \MOOJointRow{\{E\mathbin{\Vert} C_{2a}\}}{(0,0,-1)}{0}{0}{(0,0,0)}{(0,0,0)}
}
\MOOJointClass{4}{b}{\(G_{b}=\bigl\{\)\(\{E\mathbin{\Vert} E\}\),\allowbreak{} \(\{E\mathbin{\Vert} C_{2a}\}\),\allowbreak{} \(\{E\mathbin{\Vert} I\}\),\allowbreak{} \(\{E\mathbin{\Vert} \sigma_{da}\}\),\allowbreak{} \(\{C_{2\perp}\Theta\mathbin{\Vert} C_{2z}\}\),\allowbreak{} \(\{C_{2\perp}\Theta\mathbin{\Vert} C_{2b}\}\),\allowbreak{} \(\{C_{2\perp}\Theta\mathbin{\Vert} \sigma_{z}\}\),\allowbreak{} \(\{C_{2\perp}\Theta\mathbin{\Vert} \sigma_{db}\}\)\(\bigr\}\)}{
  \MOOJointRow{\{E\mathbin{\Vert} E\}}{(1,1,0)}{0}{0}{(0,0,0)}{(M_{1},M_{1},0)}
  \MOOJointRow{\{E\mathbin{\Vert} C_{2z}\}}{(-1,-1,0)}{0}{0}{(0,0,0)}{(-M_{1},-M_{1},0)}
  \MOOJointRow{\{\Theta\mathbin{\Vert} C_{4z}^{+}\}}{(-1,1,0)}{0}{0}{(0,0,0)}{(M_{1},-M_{1},0)}
  \MOOJointRow{\{\Theta\mathbin{\Vert} C_{4z}^{-}\}}{(1,-1,0)}{0}{0}{(0,0,0)}{(-M_{1},M_{1},0)}
}
\MOOJointClass{4}{c}{\(G_{c}=\bigl\{\)\(\{E\mathbin{\Vert} E\}\),\allowbreak{} \(\{E\mathbin{\Vert} I\}\),\allowbreak{} \(\{\Theta\mathbin{\Vert} C_{2y}\}\),\allowbreak{} \(\{\Theta\mathbin{\Vert} \sigma_{y}\}\),\allowbreak{} \(\{C_{2\perp}\Theta\mathbin{\Vert} C_{2z}\}\),\allowbreak{} \(\{C_{2\perp}\Theta\mathbin{\Vert} \sigma_{z}\}\),\allowbreak{} \(\{C_{2\perp}\mathbin{\Vert} C_{2x}\}\),\allowbreak{} \(\{C_{2\perp}\mathbin{\Vert} \sigma_{x}\}\)\(\bigr\}\)}{
  \MOOJointRow{\{E\mathbin{\Vert} E\}}{(0,1,0)}{0}{0}{(0,0,0)}{(M_{1},0,0)}
  \MOOJointRow{\{E\mathbin{\Vert} C_{2z}\}}{(0,-1,0)}{0}{0}{(0,0,0)}{(-M_{1},0,0)}
  \MOOJointRow{\{E\mathbin{\Vert} C_{2a}\}}{(1,0,0)}{0}{0}{(0,0,0)}{(0,M_{1},0)}
  \MOOJointRow{\{E\mathbin{\Vert} C_{2b}\}}{(-1,0,0)}{0}{0}{(0,0,0)}{(0,-M_{1},0)}
}
\MOOJointClass{8}{d}{\(G_{d}=\bigl\{\)\(\{E\mathbin{\Vert} E\}\),\allowbreak{} \(\{E\mathbin{\Vert} I\}\),\allowbreak{} \(\{C_{2\perp}\Theta\mathbin{\Vert} C_{2z}\}\),\allowbreak{} \(\{C_{2\perp}\Theta\mathbin{\Vert} \sigma_{z}\}\)\(\bigr\}\)}{
  \MOOJointRow{\{E\mathbin{\Vert} E\}}{(n_{x},n_{y},0)}{0}{0}{(0,0,0)}{(M_{2},M_{1},0)}
  \MOOJointRow{\{E\mathbin{\Vert} C_{2z}\}}{(-n_{x},-n_{y},0)}{0}{0}{(0,0,0)}{(-M_{2},-M_{1},0)}
  \MOOJointRow{\{E\mathbin{\Vert} C_{2a}\}}{(n_{y},n_{x},0)}{0}{0}{(0,0,0)}{(M_{1},M_{2},0)}
  \MOOJointRow{\{E\mathbin{\Vert} C_{2b}\}}{(-n_{y},-n_{x},0)}{0}{0}{(0,0,0)}{(-M_{1},-M_{2},0)}
  \MOOJointRow{\{\Theta\mathbin{\Vert} C_{4z}^{+}\}}{(-n_{y},n_{x},0)}{0}{0}{(0,0,0)}{(M_{1},-M_{2},0)}
  \MOOJointRow{\{\Theta\mathbin{\Vert} C_{4z}^{-}\}}{(n_{y},-n_{x},0)}{0}{0}{(0,0,0)}{(-M_{1},M_{2},0)}
  \MOOJointRow{\{\Theta\mathbin{\Vert} C_{2y}\}}{(-n_{x},n_{y},0)}{0}{0}{(0,0,0)}{(M_{2},-M_{1},0)}
  \MOOJointRow{\{\Theta\mathbin{\Vert} C_{2x}\}}{(n_{x},-n_{y},0)}{0}{0}{(0,0,0)}{(-M_{2},M_{1},0)}
}
\MOOJointClass{8}{e}{\(G_{e}=\bigl\{\)\(\{E\mathbin{\Vert} E\}\),\allowbreak{} \(\{E\mathbin{\Vert} I\}\),\allowbreak{} \(\{C_{2\perp}\Theta\mathbin{\Vert} C_{2a}\}\),\allowbreak{} \(\{C_{2\perp}\Theta\mathbin{\Vert} \sigma_{da}\}\)\(\bigr\}\)}{
  \MOOJointRow{\{E\mathbin{\Vert} E\}}{(n_{x},-n_{x},n_{z})}{0}{0}{(0,0,0)}{(-M_{2},M_{2},M_{1})}
  \MOOJointRow{\{E\mathbin{\Vert} C_{2z}\}}{(-n_{x},n_{x},n_{z})}{0}{0}{(0,0,0)}{(M_{2},-M_{2},M_{1})}
  \MOOJointRow{\{E\mathbin{\Vert} C_{2a}\}}{(-n_{x},n_{x},-n_{z})}{0}{0}{(0,0,0)}{(M_{2},-M_{2},-M_{1})}
  \MOOJointRow{\{E\mathbin{\Vert} C_{2b}\}}{(n_{x},-n_{x},-n_{z})}{0}{0}{(0,0,0)}{(-M_{2},M_{2},-M_{1})}
  \MOOJointRow{\{\Theta\mathbin{\Vert} C_{4z}^{+}\}}{(n_{x},n_{x},n_{z})}{0}{0}{(0,0,0)}{(M_{2},M_{2},-M_{1})}
  \MOOJointRow{\{\Theta\mathbin{\Vert} C_{4z}^{-}\}}{(-n_{x},-n_{x},n_{z})}{0}{0}{(0,0,0)}{(-M_{2},-M_{2},-M_{1})}
  \MOOJointRow{\{\Theta\mathbin{\Vert} C_{2y}\}}{(-n_{x},-n_{x},-n_{z})}{0}{0}{(0,0,0)}{(-M_{2},-M_{2},M_{1})}
  \MOOJointRow{\{\Theta\mathbin{\Vert} C_{2x}\}}{(n_{x},n_{x},-n_{z})}{0}{0}{(0,0,0)}{(M_{2},M_{2},M_{1})}
}
\MOOJointClass{8}{f}{\(G_{f}=\bigl\{\)\(\{E\mathbin{\Vert} E\}\),\allowbreak{} \(\{E\mathbin{\Vert} I\}\),\allowbreak{} \(\{C_{2\perp}\mathbin{\Vert} C_{2y}\}\),\allowbreak{} \(\{C_{2\perp}\mathbin{\Vert} \sigma_{y}\}\)\(\bigr\}\)}{
  \MOOJointRow{\{E\mathbin{\Vert} E\}}{(n_{x},0,n_{z})}{0}{0}{(0,0,0)}{(0,M_{1},0)}
  \MOOJointRow{\{E\mathbin{\Vert} C_{2z}\}}{(-n_{x},0,n_{z})}{0}{0}{(0,0,0)}{(0,-M_{1},0)}
  \MOOJointRow{\{E\mathbin{\Vert} C_{2a}\}}{(0,n_{x},-n_{z})}{0}{0}{(0,0,0)}{(M_{1},0,0)}
  \MOOJointRow{\{E\mathbin{\Vert} C_{2b}\}}{(0,-n_{x},-n_{z})}{0}{0}{(0,0,0)}{(-M_{1},0,0)}
  \MOOJointRow{\{\Theta\mathbin{\Vert} C_{4z}^{+}\}}{(0,n_{x},n_{z})}{0}{0}{(0,0,0)}{(M_{1},0,0)}
  \MOOJointRow{\{\Theta\mathbin{\Vert} C_{4z}^{-}\}}{(0,-n_{x},n_{z})}{0}{0}{(0,0,0)}{(-M_{1},0,0)}
  \MOOJointRow{\{\Theta\mathbin{\Vert} C_{2y}\}}{(-n_{x},0,-n_{z})}{0}{0}{(0,0,0)}{(0,-M_{1},0)}
  \MOOJointRow{\{\Theta\mathbin{\Vert} C_{2x}\}}{(n_{x},0,-n_{z})}{0}{0}{(0,0,0)}{(0,M_{1},0)}
}
\MOOJointClass{16}{g}{\(G_{g}=\bigl\{\)\(\{E\mathbin{\Vert} E\}\),\allowbreak{} \(\{E\mathbin{\Vert} I\}\)\(\bigr\}\)}{
  \MOOJointRow{\{E\mathbin{\Vert} E\}}{(n_{x},n_{y},n_{z})}{0}{0}{(0,0,0)}{(M_{3},M_{2},M_{1})}
  \MOOJointRow{\{E\mathbin{\Vert} C_{2z}\}}{(-n_{x},-n_{y},n_{z})}{0}{0}{(0,0,0)}{(-M_{3},-M_{2},M_{1})}
  \MOOJointRow{\{E\mathbin{\Vert} C_{2a}\}}{(n_{y},n_{x},-n_{z})}{0}{0}{(0,0,0)}{(M_{2},M_{3},-M_{1})}
  \MOOJointRow{\{E\mathbin{\Vert} C_{2b}\}}{(-n_{y},-n_{x},-n_{z})}{0}{0}{(0,0,0)}{(-M_{2},-M_{3},-M_{1})}
  \MOOJointRow{\{\Theta\mathbin{\Vert} C_{4z}^{+}\}}{(-n_{y},n_{x},n_{z})}{0}{0}{(0,0,0)}{(M_{2},-M_{3},-M_{1})}
  \MOOJointRow{\{\Theta\mathbin{\Vert} C_{4z}^{-}\}}{(n_{y},-n_{x},n_{z})}{0}{0}{(0,0,0)}{(-M_{2},M_{3},-M_{1})}
  \MOOJointRow{\{\Theta\mathbin{\Vert} C_{2y}\}}{(-n_{x},n_{y},-n_{z})}{0}{0}{(0,0,0)}{(M_{3},-M_{2},M_{1})}
  \MOOJointRow{\{\Theta\mathbin{\Vert} C_{2x}\}}{(n_{x},-n_{y},-n_{z})}{0}{0}{(0,0,0)}{(-M_{3},M_{2},M_{1})}
  \MOOJointRow{\{C_{2\perp}\Theta\mathbin{\Vert} E\}}{(-n_{x},-n_{y},-n_{z})}{0}{0}{(0,0,0)}{(-M_{3},-M_{2},-M_{1})}
  \MOOJointRow{\{C_{2\perp}\Theta\mathbin{\Vert} C_{2z}\}}{(n_{x},n_{y},-n_{z})}{0}{0}{(0,0,0)}{(M_{3},M_{2},-M_{1})}
  \MOOJointRow{\{C_{2\perp}\Theta\mathbin{\Vert} C_{2a}\}}{(-n_{y},-n_{x},n_{z})}{0}{0}{(0,0,0)}{(-M_{2},-M_{3},M_{1})}
  \MOOJointRow{\{C_{2\perp}\Theta\mathbin{\Vert} C_{2b}\}}{(n_{y},n_{x},n_{z})}{0}{0}{(0,0,0)}{(M_{2},M_{3},M_{1})}
  \MOOJointRow{\{C_{2\perp}\mathbin{\Vert} C_{4z}^{+}\}}{(n_{y},-n_{x},-n_{z})}{0}{0}{(0,0,0)}{(-M_{2},M_{3},M_{1})}
  \MOOJointRow{\{C_{2\perp}\mathbin{\Vert} C_{4z}^{-}\}}{(-n_{y},n_{x},-n_{z})}{0}{0}{(0,0,0)}{(M_{2},-M_{3},M_{1})}
  \MOOJointRow{\{C_{2\perp}\mathbin{\Vert} C_{2y}\}}{(n_{x},-n_{y},n_{z})}{0}{0}{(0,0,0)}{(-M_{3},M_{2},-M_{1})}
  \MOOJointRow{\{C_{2\perp}\mathbin{\Vert} C_{2x}\}}{(-n_{x},n_{y},n_{z})}{0}{0}{(0,0,0)}{(M_{3},-M_{2},-M_{1})}
}
\MOOJointEndTable

\MOOJointTable{Wyckoff MOOs and tensorial forms for \mbox{\texttt{123.1.2.7.L}}, \mbox{\texttt{124.1.2.7.L}}, \mbox{\texttt{125.1.2.7.L}}, \mbox{\texttt{126.1.2.7.L}}, \mbox{\texttt{127.1.2.7.L}}, \mbox{\texttt{128.1.2.7.L}}, \mbox{\texttt{129.1.2.7.L}}, \mbox{\texttt{130.1.2.7.L}}, \mbox{\texttt{131.1.2.7.L}}, \mbox{\texttt{132.1.2.7.L}}, \mbox{\texttt{133.1.2.7.L}}, \mbox{\texttt{134.1.2.7.L}}, \mbox{\texttt{135.1.2.7.L}}, \mbox{\texttt{136.1.2.7.L}}, \mbox{\texttt{137.1.2.7.L}}, \mbox{\texttt{138.1.2.7.L}}, \mbox{\texttt{139.1.2.6.L}}, \mbox{\texttt{140.1.2.6.L}}, \mbox{\texttt{141.1.2.6.L}}, \mbox{\texttt{142.1.2.6.L}}}{tab:magnetic-orientation-079,tab:moo-responses-079}
\MOOJointClass{2}{a}{\(G_{a}=\bigl\{\)\(\{E\mathbin{\Vert} E\}\),\allowbreak{} \(\{E\mathbin{\Vert} C_{2z}\}\),\allowbreak{} \(\{E\mathbin{\Vert} I\}\),\allowbreak{} \(\{E\mathbin{\Vert} \sigma_{z}\}\),\allowbreak{} \(\{\Theta\mathbin{\Vert} C_{4z}^{+}\}\),\allowbreak{} \(\{\Theta\mathbin{\Vert} C_{4z}^{-}\}\),\allowbreak{} \(\{\Theta\mathbin{\Vert} S_{4z}^{-}\}\),\allowbreak{} \(\{\Theta\mathbin{\Vert} S_{4z}^{+}\}\),\allowbreak{} \(\{C_{2\perp}\Theta\mathbin{\Vert} C_{2y}\}\),\allowbreak{} \(\{C_{2\perp}\Theta\mathbin{\Vert} C_{2x}\}\),\allowbreak{} \(\{C_{2\perp}\Theta\mathbin{\Vert} \sigma_{y}\}\),\allowbreak{} \(\{C_{2\perp}\Theta\mathbin{\Vert} \sigma_{x}\}\),\allowbreak{} \(\{C_{2\perp}\mathbin{\Vert} C_{2b}\}\),\allowbreak{} \(\{C_{2\perp}\mathbin{\Vert} C_{2a}\}\),\allowbreak{} \(\{C_{2\perp}\mathbin{\Vert} \sigma_{db}\}\),\allowbreak{} \(\{C_{2\perp}\mathbin{\Vert} \sigma_{da}\}\)\(\bigr\}\)}{
  \MOOJointRow{\{E\mathbin{\Vert} E\}}{(0,0,1)}{0}{0}{(0,0,0)}{(0,0,0)}
  \MOOJointRow{\{E\mathbin{\Vert} C_{2y}\}}{(0,0,-1)}{0}{0}{(0,0,0)}{(0,0,0)}
}
\MOOJointClass{4}{b}{\(G_{b}=\bigl\{\)\(\{E\mathbin{\Vert} E\}\),\allowbreak{} \(\{E\mathbin{\Vert} C_{2y}\}\),\allowbreak{} \(\{E\mathbin{\Vert} I\}\),\allowbreak{} \(\{E\mathbin{\Vert} \sigma_{y}\}\),\allowbreak{} \(\{C_{2\perp}\Theta\mathbin{\Vert} C_{2z}\}\),\allowbreak{} \(\{C_{2\perp}\Theta\mathbin{\Vert} C_{2x}\}\),\allowbreak{} \(\{C_{2\perp}\Theta\mathbin{\Vert} \sigma_{z}\}\),\allowbreak{} \(\{C_{2\perp}\Theta\mathbin{\Vert} \sigma_{x}\}\)\(\bigr\}\)}{
  \MOOJointRow{\{E\mathbin{\Vert} E\}}{(0,1,0)}{0}{0}{(0,0,0)}{(0,M_{1},0)}
  \MOOJointRow{\{E\mathbin{\Vert} C_{2z}\}}{(0,-1,0)}{0}{0}{(0,0,0)}{(0,-M_{1},0)}
  \MOOJointRow{\{\Theta\mathbin{\Vert} C_{4z}^{+}\}}{(-1,0,0)}{0}{0}{(0,0,0)}{(M_{1},0,0)}
  \MOOJointRow{\{\Theta\mathbin{\Vert} C_{4z}^{-}\}}{(1,0,0)}{0}{0}{(0,0,0)}{(-M_{1},0,0)}
}
\MOOJointClass{4}{c}{\(G_{c}=\bigl\{\)\(\{E\mathbin{\Vert} E\}\),\allowbreak{} \(\{E\mathbin{\Vert} I\}\),\allowbreak{} \(\{\Theta\mathbin{\Vert} C_{2b}\}\),\allowbreak{} \(\{\Theta\mathbin{\Vert} \sigma_{db}\}\),\allowbreak{} \(\{C_{2\perp}\Theta\mathbin{\Vert} C_{2z}\}\),\allowbreak{} \(\{C_{2\perp}\Theta\mathbin{\Vert} \sigma_{z}\}\),\allowbreak{} \(\{C_{2\perp}\mathbin{\Vert} C_{2a}\}\),\allowbreak{} \(\{C_{2\perp}\mathbin{\Vert} \sigma_{da}\}\)\(\bigr\}\)}{
  \MOOJointRow{\{E\mathbin{\Vert} E\}}{(1,-1,0)}{0}{0}{(0,0,0)}{(M_{1},M_{1},0)}
  \MOOJointRow{\{E\mathbin{\Vert} C_{2z}\}}{(-1,1,0)}{0}{0}{(0,0,0)}{(-M_{1},-M_{1},0)}
  \MOOJointRow{\{E\mathbin{\Vert} C_{2y}\}}{(-1,-1,0)}{0}{0}{(0,0,0)}{(-M_{1},M_{1},0)}
  \MOOJointRow{\{E\mathbin{\Vert} C_{2x}\}}{(1,1,0)}{0}{0}{(0,0,0)}{(M_{1},-M_{1},0)}
}
\MOOJointClass{8}{d}{\(G_{d}=\bigl\{\)\(\{E\mathbin{\Vert} E\}\),\allowbreak{} \(\{E\mathbin{\Vert} I\}\),\allowbreak{} \(\{C_{2\perp}\Theta\mathbin{\Vert} C_{2z}\}\),\allowbreak{} \(\{C_{2\perp}\Theta\mathbin{\Vert} \sigma_{z}\}\)\(\bigr\}\)}{
  \MOOJointRow{\{E\mathbin{\Vert} E\}}{(n_{x},n_{y},0)}{0}{0}{(0,0,0)}{(M_{2},M_{1},0)}
  \MOOJointRow{\{E\mathbin{\Vert} C_{2z}\}}{(-n_{x},-n_{y},0)}{0}{0}{(0,0,0)}{(-M_{2},-M_{1},0)}
  \MOOJointRow{\{E\mathbin{\Vert} C_{2y}\}}{(-n_{x},n_{y},0)}{0}{0}{(0,0,0)}{(-M_{2},M_{1},0)}
  \MOOJointRow{\{E\mathbin{\Vert} C_{2x}\}}{(n_{x},-n_{y},0)}{0}{0}{(0,0,0)}{(M_{2},-M_{1},0)}
  \MOOJointRow{\{\Theta\mathbin{\Vert} C_{4z}^{+}\}}{(-n_{y},n_{x},0)}{0}{0}{(0,0,0)}{(M_{1},-M_{2},0)}
  \MOOJointRow{\{\Theta\mathbin{\Vert} C_{4z}^{-}\}}{(n_{y},-n_{x},0)}{0}{0}{(0,0,0)}{(-M_{1},M_{2},0)}
  \MOOJointRow{\{\Theta\mathbin{\Vert} C_{2b}\}}{(-n_{y},-n_{x},0)}{0}{0}{(0,0,0)}{(M_{1},M_{2},0)}
  \MOOJointRow{\{\Theta\mathbin{\Vert} C_{2a}\}}{(n_{y},n_{x},0)}{0}{0}{(0,0,0)}{(-M_{1},-M_{2},0)}
}
\MOOJointClass{8}{e}{\(G_{e}=\bigl\{\)\(\{E\mathbin{\Vert} E\}\),\allowbreak{} \(\{E\mathbin{\Vert} I\}\),\allowbreak{} \(\{C_{2\perp}\Theta\mathbin{\Vert} C_{2y}\}\),\allowbreak{} \(\{C_{2\perp}\Theta\mathbin{\Vert} \sigma_{y}\}\)\(\bigr\}\)}{
  \MOOJointRow{\{E\mathbin{\Vert} E\}}{(n_{x},0,n_{z})}{0}{0}{(0,0,0)}{(M_{2},0,M_{1})}
  \MOOJointRow{\{E\mathbin{\Vert} C_{2z}\}}{(-n_{x},0,n_{z})}{0}{0}{(0,0,0)}{(-M_{2},0,M_{1})}
  \MOOJointRow{\{E\mathbin{\Vert} C_{2y}\}}{(-n_{x},0,-n_{z})}{0}{0}{(0,0,0)}{(-M_{2},0,-M_{1})}
  \MOOJointRow{\{E\mathbin{\Vert} C_{2x}\}}{(n_{x},0,-n_{z})}{0}{0}{(0,0,0)}{(M_{2},0,-M_{1})}
  \MOOJointRow{\{\Theta\mathbin{\Vert} C_{4z}^{+}\}}{(0,n_{x},n_{z})}{0}{0}{(0,0,0)}{(0,-M_{2},-M_{1})}
  \MOOJointRow{\{\Theta\mathbin{\Vert} C_{4z}^{-}\}}{(0,-n_{x},n_{z})}{0}{0}{(0,0,0)}{(0,M_{2},-M_{1})}
  \MOOJointRow{\{\Theta\mathbin{\Vert} C_{2b}\}}{(0,-n_{x},-n_{z})}{0}{0}{(0,0,0)}{(0,M_{2},M_{1})}
  \MOOJointRow{\{\Theta\mathbin{\Vert} C_{2a}\}}{(0,n_{x},-n_{z})}{0}{0}{(0,0,0)}{(0,-M_{2},M_{1})}
}
\MOOJointClass{8}{f}{\(G_{f}=\bigl\{\)\(\{E\mathbin{\Vert} E\}\),\allowbreak{} \(\{E\mathbin{\Vert} I\}\),\allowbreak{} \(\{C_{2\perp}\mathbin{\Vert} C_{2b}\}\),\allowbreak{} \(\{C_{2\perp}\mathbin{\Vert} \sigma_{db}\}\)\(\bigr\}\)}{
  \MOOJointRow{\{E\mathbin{\Vert} E\}}{(n_{x},n_{x},n_{z})}{0}{0}{(0,0,0)}{(-M_{1},M_{1},0)}
  \MOOJointRow{\{E\mathbin{\Vert} C_{2z}\}}{(-n_{x},-n_{x},n_{z})}{0}{0}{(0,0,0)}{(M_{1},-M_{1},0)}
  \MOOJointRow{\{E\mathbin{\Vert} C_{2y}\}}{(-n_{x},n_{x},-n_{z})}{0}{0}{(0,0,0)}{(M_{1},M_{1},0)}
  \MOOJointRow{\{E\mathbin{\Vert} C_{2x}\}}{(n_{x},-n_{x},-n_{z})}{0}{0}{(0,0,0)}{(-M_{1},-M_{1},0)}
  \MOOJointRow{\{\Theta\mathbin{\Vert} C_{4z}^{+}\}}{(-n_{x},n_{x},n_{z})}{0}{0}{(0,0,0)}{(M_{1},M_{1},0)}
  \MOOJointRow{\{\Theta\mathbin{\Vert} C_{4z}^{-}\}}{(n_{x},-n_{x},n_{z})}{0}{0}{(0,0,0)}{(-M_{1},-M_{1},0)}
  \MOOJointRow{\{\Theta\mathbin{\Vert} C_{2b}\}}{(-n_{x},-n_{x},-n_{z})}{0}{0}{(0,0,0)}{(M_{1},-M_{1},0)}
  \MOOJointRow{\{\Theta\mathbin{\Vert} C_{2a}\}}{(n_{x},n_{x},-n_{z})}{0}{0}{(0,0,0)}{(-M_{1},M_{1},0)}
}
\MOOJointClass{16}{g}{\(G_{g}=\bigl\{\)\(\{E\mathbin{\Vert} E\}\),\allowbreak{} \(\{E\mathbin{\Vert} I\}\)\(\bigr\}\)}{
  \MOOJointRow{\{E\mathbin{\Vert} E\}}{(n_{x},n_{y},n_{z})}{0}{0}{(0,0,0)}{(M_{3},M_{2},M_{1})}
  \MOOJointRow{\{E\mathbin{\Vert} C_{2z}\}}{(-n_{x},-n_{y},n_{z})}{0}{0}{(0,0,0)}{(-M_{3},-M_{2},M_{1})}
  \MOOJointRow{\{E\mathbin{\Vert} C_{2y}\}}{(-n_{x},n_{y},-n_{z})}{0}{0}{(0,0,0)}{(-M_{3},M_{2},-M_{1})}
  \MOOJointRow{\{E\mathbin{\Vert} C_{2x}\}}{(n_{x},-n_{y},-n_{z})}{0}{0}{(0,0,0)}{(M_{3},-M_{2},-M_{1})}
  \MOOJointRow{\{\Theta\mathbin{\Vert} C_{4z}^{+}\}}{(-n_{y},n_{x},n_{z})}{0}{0}{(0,0,0)}{(M_{2},-M_{3},-M_{1})}
  \MOOJointRow{\{\Theta\mathbin{\Vert} C_{4z}^{-}\}}{(n_{y},-n_{x},n_{z})}{0}{0}{(0,0,0)}{(-M_{2},M_{3},-M_{1})}
  \MOOJointRow{\{\Theta\mathbin{\Vert} C_{2b}\}}{(-n_{y},-n_{x},-n_{z})}{0}{0}{(0,0,0)}{(M_{2},M_{3},M_{1})}
  \MOOJointRow{\{\Theta\mathbin{\Vert} C_{2a}\}}{(n_{y},n_{x},-n_{z})}{0}{0}{(0,0,0)}{(-M_{2},-M_{3},M_{1})}
  \MOOJointRow{\{C_{2\perp}\Theta\mathbin{\Vert} E\}}{(-n_{x},-n_{y},-n_{z})}{0}{0}{(0,0,0)}{(-M_{3},-M_{2},-M_{1})}
  \MOOJointRow{\{C_{2\perp}\Theta\mathbin{\Vert} C_{2z}\}}{(n_{x},n_{y},-n_{z})}{0}{0}{(0,0,0)}{(M_{3},M_{2},-M_{1})}
  \MOOJointRow{\{C_{2\perp}\Theta\mathbin{\Vert} C_{2y}\}}{(n_{x},-n_{y},n_{z})}{0}{0}{(0,0,0)}{(M_{3},-M_{2},M_{1})}
  \MOOJointRow{\{C_{2\perp}\Theta\mathbin{\Vert} C_{2x}\}}{(-n_{x},n_{y},n_{z})}{0}{0}{(0,0,0)}{(-M_{3},M_{2},M_{1})}
  \MOOJointRow{\{C_{2\perp}\mathbin{\Vert} C_{4z}^{+}\}}{(n_{y},-n_{x},-n_{z})}{0}{0}{(0,0,0)}{(-M_{2},M_{3},M_{1})}
  \MOOJointRow{\{C_{2\perp}\mathbin{\Vert} C_{4z}^{-}\}}{(-n_{y},n_{x},-n_{z})}{0}{0}{(0,0,0)}{(M_{2},-M_{3},M_{1})}
  \MOOJointRow{\{C_{2\perp}\mathbin{\Vert} C_{2b}\}}{(n_{y},n_{x},n_{z})}{0}{0}{(0,0,0)}{(-M_{2},-M_{3},-M_{1})}
  \MOOJointRow{\{C_{2\perp}\mathbin{\Vert} C_{2a}\}}{(-n_{y},-n_{x},n_{z})}{0}{0}{(0,0,0)}{(M_{2},M_{3},-M_{1})}
}
\MOOJointEndTable

\MOOJointTable{Wyckoff MOOs and tensorial forms for \mbox{\texttt{123.2.1.1.L}}, \mbox{\texttt{123.2.1.2.L}}, \mbox{\texttt{123.2.1.3.L}}, \mbox{\texttt{123.2.1.4.L}}, \mbox{\texttt{123.2.1.5.L}}, \mbox{\texttt{123.2.1.6.L}}, \mbox{\texttt{123.2.1.7.L}}, \mbox{\texttt{123.2.1.8.L}}, \mbox{\texttt{123.2.1.9.L}}, \mbox{\texttt{123.2.1.10.L}}, \mbox{\texttt{124.2.1.1.L}}, \mbox{\texttt{124.2.1.2.L}}, \mbox{\texttt{124.2.1.3.L}}, \mbox{\texttt{124.2.1.4.L}}, \mbox{\texttt{125.2.1.1.L}}, \mbox{\texttt{125.2.1.2.L}}, \mbox{\texttt{125.2.1.3.L}}, \mbox{\texttt{125.2.1.4.L}}, \mbox{\texttt{127.2.1.1.L}}, \mbox{\texttt{127.2.1.2.L}}, \mbox{\texttt{127.2.1.3.L}}, \mbox{\texttt{127.2.1.4.L}}, \mbox{\texttt{129.2.1.1.L}}, \mbox{\texttt{129.2.1.2.L}}, \mbox{\texttt{129.2.1.3.L}}, \mbox{\texttt{129.2.1.4.L}}, \mbox{\texttt{131.2.1.1.L}}, \mbox{\texttt{131.2.1.2.L}}, \mbox{\texttt{131.2.1.3.L}}, \mbox{\texttt{131.2.1.4.L}}, \mbox{\texttt{132.2.1.1.L}}, \mbox{\texttt{132.2.1.2.L}}, \mbox{\texttt{132.2.1.3.L}}, \mbox{\texttt{132.2.1.4.L}}, \mbox{\texttt{134.2.1.1.L}}, \mbox{\texttt{134.2.1.2.L}}, \mbox{\texttt{139.2.1.1.L}}, \mbox{\texttt{139.2.1.2.L}}, \mbox{\texttt{139.2.1.3.L}}, \mbox{\texttt{139.2.1.4.L}}, \mbox{\texttt{139.2.1.5.L}}, \mbox{\texttt{139.2.1.6.L}}, \mbox{\texttt{139.2.1.7.L}}, \mbox{\texttt{139.2.1.8.L}}, \mbox{\texttt{140.2.1.1.L}}, \mbox{\texttt{140.2.1.2.L}}, \mbox{\texttt{140.2.1.3.L}}, \mbox{\texttt{140.2.1.4.L}}, \mbox{\texttt{140.2.1.5.L}}, \mbox{\texttt{140.2.1.6.L}}, \mbox{\texttt{140.2.1.7.L}}, \mbox{\texttt{140.2.1.8.L}}}{tab:magnetic-orientation-080,tab:moo-responses-080}
\MOOJointClass{2}{a}{\(G_{a}=\bigl\{\)\(\{E\mathbin{\Vert} E\}\),\allowbreak{} \(\{E\mathbin{\Vert} C_{2z}\}\),\allowbreak{} \(\{E\mathbin{\Vert} C_{4z}^{+}\}\),\allowbreak{} \(\{E\mathbin{\Vert} C_{4z}^{-}\}\),\allowbreak{} \(\{E\mathbin{\Vert} I\}\),\allowbreak{} \(\{E\mathbin{\Vert} \sigma_{z}\}\),\allowbreak{} \(\{E\mathbin{\Vert} S_{4z}^{-}\}\),\allowbreak{} \(\{E\mathbin{\Vert} S_{4z}^{+}\}\),\allowbreak{} \(\{\Theta\mathbin{\Vert} E\}\),\allowbreak{} \(\{\Theta\mathbin{\Vert} C_{2z}\}\),\allowbreak{} \(\{\Theta\mathbin{\Vert} C_{4z}^{+}\}\),\allowbreak{} \(\{\Theta\mathbin{\Vert} C_{4z}^{-}\}\),\allowbreak{} \(\{\Theta\mathbin{\Vert} I\}\),\allowbreak{} \(\{\Theta\mathbin{\Vert} \sigma_{z}\}\),\allowbreak{} \(\{\Theta\mathbin{\Vert} S_{4z}^{-}\}\),\allowbreak{} \(\{\Theta\mathbin{\Vert} S_{4z}^{+}\}\),\allowbreak{} \(\{C_{2\perp}\Theta\mathbin{\Vert} C_{2y}\}\),\allowbreak{} \(\{C_{2\perp}\Theta\mathbin{\Vert} C_{2x}\}\),\allowbreak{} \(\{C_{2\perp}\Theta\mathbin{\Vert} C_{2a}\}\),\allowbreak{} \(\{C_{2\perp}\Theta\mathbin{\Vert} C_{2b}\}\),\allowbreak{} \(\{C_{2\perp}\Theta\mathbin{\Vert} \sigma_{y}\}\),\allowbreak{} \(\{C_{2\perp}\Theta\mathbin{\Vert} \sigma_{x}\}\),\allowbreak{} \(\{C_{2\perp}\Theta\mathbin{\Vert} \sigma_{da}\}\),\allowbreak{} \(\{C_{2\perp}\Theta\mathbin{\Vert} \sigma_{db}\}\),\allowbreak{} \(\{C_{2\perp}\mathbin{\Vert} C_{2y}\}\),\allowbreak{} \(\{C_{2\perp}\mathbin{\Vert} C_{2x}\}\),\allowbreak{} \(\{C_{2\perp}\mathbin{\Vert} C_{2a}\}\),\allowbreak{} \(\{C_{2\perp}\mathbin{\Vert} C_{2b}\}\),\allowbreak{} \(\{C_{2\perp}\mathbin{\Vert} \sigma_{y}\}\),\allowbreak{} \(\{C_{2\perp}\mathbin{\Vert} \sigma_{x}\}\),\allowbreak{} \(\{C_{2\perp}\mathbin{\Vert} \sigma_{da}\}\),\allowbreak{} \(\{C_{2\perp}\mathbin{\Vert} \sigma_{db}\}\)\(\bigr\}\)}{
  \MOOJointRow{\{E\mathbin{\Vert} E\}}{(0,0,1)}{0}{0}{(0,0,0)}{(0,0,0)}
  \MOOJointRow{\{E\mathbin{\Vert} C_{2y}\}}{(0,0,-1)}{0}{0}{(0,0,0)}{(0,0,0)}
}
\MOOJointClass{4}{b}{\(G_{b}=\bigl\{\)\(\{E\mathbin{\Vert} E\}\),\allowbreak{} \(\{E\mathbin{\Vert} C_{2y}\}\),\allowbreak{} \(\{E\mathbin{\Vert} I\}\),\allowbreak{} \(\{E\mathbin{\Vert} \sigma_{y}\}\),\allowbreak{} \(\{\Theta\mathbin{\Vert} E\}\),\allowbreak{} \(\{\Theta\mathbin{\Vert} C_{2y}\}\),\allowbreak{} \(\{\Theta\mathbin{\Vert} I\}\),\allowbreak{} \(\{\Theta\mathbin{\Vert} \sigma_{y}\}\),\allowbreak{} \(\{C_{2\perp}\Theta\mathbin{\Vert} C_{2z}\}\),\allowbreak{} \(\{C_{2\perp}\Theta\mathbin{\Vert} C_{2x}\}\),\allowbreak{} \(\{C_{2\perp}\Theta\mathbin{\Vert} \sigma_{z}\}\),\allowbreak{} \(\{C_{2\perp}\Theta\mathbin{\Vert} \sigma_{x}\}\),\allowbreak{} \(\{C_{2\perp}\mathbin{\Vert} C_{2z}\}\),\allowbreak{} \(\{C_{2\perp}\mathbin{\Vert} C_{2x}\}\),\allowbreak{} \(\{C_{2\perp}\mathbin{\Vert} \sigma_{z}\}\),\allowbreak{} \(\{C_{2\perp}\mathbin{\Vert} \sigma_{x}\}\)\(\bigr\}\)}{
  \MOOJointRow{\{E\mathbin{\Vert} E\}}{(0,1,0)}{0}{0}{(0,0,0)}{(0,0,0)}
  \MOOJointRow{\{E\mathbin{\Vert} C_{2z}\}}{(0,-1,0)}{0}{0}{(0,0,0)}{(0,0,0)}
  \MOOJointRow{\{E\mathbin{\Vert} C_{4z}^{+}\}}{(-1,0,0)}{0}{0}{(0,0,0)}{(0,0,0)}
  \MOOJointRow{\{E\mathbin{\Vert} C_{4z}^{-}\}}{(1,0,0)}{0}{0}{(0,0,0)}{(0,0,0)}
}
\MOOJointClass{4}{c}{\(G_{c}=\bigl\{\)\(\{E\mathbin{\Vert} E\}\),\allowbreak{} \(\{E\mathbin{\Vert} C_{2b}\}\),\allowbreak{} \(\{E\mathbin{\Vert} I\}\),\allowbreak{} \(\{E\mathbin{\Vert} \sigma_{db}\}\),\allowbreak{} \(\{\Theta\mathbin{\Vert} E\}\),\allowbreak{} \(\{\Theta\mathbin{\Vert} C_{2b}\}\),\allowbreak{} \(\{\Theta\mathbin{\Vert} I\}\),\allowbreak{} \(\{\Theta\mathbin{\Vert} \sigma_{db}\}\),\allowbreak{} \(\{C_{2\perp}\Theta\mathbin{\Vert} C_{2z}\}\),\allowbreak{} \(\{C_{2\perp}\Theta\mathbin{\Vert} C_{2a}\}\),\allowbreak{} \(\{C_{2\perp}\Theta\mathbin{\Vert} \sigma_{z}\}\),\allowbreak{} \(\{C_{2\perp}\Theta\mathbin{\Vert} \sigma_{da}\}\),\allowbreak{} \(\{C_{2\perp}\mathbin{\Vert} C_{2z}\}\),\allowbreak{} \(\{C_{2\perp}\mathbin{\Vert} C_{2a}\}\),\allowbreak{} \(\{C_{2\perp}\mathbin{\Vert} \sigma_{z}\}\),\allowbreak{} \(\{C_{2\perp}\mathbin{\Vert} \sigma_{da}\}\)\(\bigr\}\)}{
  \MOOJointRow{\{E\mathbin{\Vert} E\}}{(1,-1,0)}{0}{0}{(0,0,0)}{(0,0,0)}
  \MOOJointRow{\{E\mathbin{\Vert} C_{2z}\}}{(-1,1,0)}{0}{0}{(0,0,0)}{(0,0,0)}
  \MOOJointRow{\{E\mathbin{\Vert} C_{4z}^{+}\}}{(1,1,0)}{0}{0}{(0,0,0)}{(0,0,0)}
  \MOOJointRow{\{E\mathbin{\Vert} C_{4z}^{-}\}}{(-1,-1,0)}{0}{0}{(0,0,0)}{(0,0,0)}
}
\MOOJointClass{8}{d}{\(G_{d}=\bigl\{\)\(\{E\mathbin{\Vert} E\}\),\allowbreak{} \(\{E\mathbin{\Vert} I\}\),\allowbreak{} \(\{\Theta\mathbin{\Vert} E\}\),\allowbreak{} \(\{\Theta\mathbin{\Vert} I\}\),\allowbreak{} \(\{C_{2\perp}\Theta\mathbin{\Vert} C_{2z}\}\),\allowbreak{} \(\{C_{2\perp}\Theta\mathbin{\Vert} \sigma_{z}\}\),\allowbreak{} \(\{C_{2\perp}\mathbin{\Vert} C_{2z}\}\),\allowbreak{} \(\{C_{2\perp}\mathbin{\Vert} \sigma_{z}\}\)\(\bigr\}\)}{
  \MOOJointRow{\{E\mathbin{\Vert} E\}}{(n_{x},n_{y},0)}{0}{0}{(0,0,0)}{(0,0,0)}
  \MOOJointRow{\{E\mathbin{\Vert} C_{2z}\}}{(-n_{x},-n_{y},0)}{0}{0}{(0,0,0)}{(0,0,0)}
  \MOOJointRow{\{E\mathbin{\Vert} C_{4z}^{+}\}}{(-n_{y},n_{x},0)}{0}{0}{(0,0,0)}{(0,0,0)}
  \MOOJointRow{\{E\mathbin{\Vert} C_{4z}^{-}\}}{(n_{y},-n_{x},0)}{0}{0}{(0,0,0)}{(0,0,0)}
  \MOOJointRow{\{E\mathbin{\Vert} C_{2y}\}}{(-n_{x},n_{y},0)}{0}{0}{(0,0,0)}{(0,0,0)}
  \MOOJointRow{\{E\mathbin{\Vert} C_{2x}\}}{(n_{x},-n_{y},0)}{0}{0}{(0,0,0)}{(0,0,0)}
  \MOOJointRow{\{E\mathbin{\Vert} C_{2a}\}}{(n_{y},n_{x},0)}{0}{0}{(0,0,0)}{(0,0,0)}
  \MOOJointRow{\{E\mathbin{\Vert} C_{2b}\}}{(-n_{y},-n_{x},0)}{0}{0}{(0,0,0)}{(0,0,0)}
}
\MOOJointClass{8}{e}{\(G_{e}=\bigl\{\)\(\{E\mathbin{\Vert} E\}\),\allowbreak{} \(\{E\mathbin{\Vert} I\}\),\allowbreak{} \(\{\Theta\mathbin{\Vert} E\}\),\allowbreak{} \(\{\Theta\mathbin{\Vert} I\}\),\allowbreak{} \(\{C_{2\perp}\Theta\mathbin{\Vert} C_{2y}\}\),\allowbreak{} \(\{C_{2\perp}\Theta\mathbin{\Vert} \sigma_{y}\}\),\allowbreak{} \(\{C_{2\perp}\mathbin{\Vert} C_{2y}\}\),\allowbreak{} \(\{C_{2\perp}\mathbin{\Vert} \sigma_{y}\}\)\(\bigr\}\)}{
  \MOOJointRow{\{E\mathbin{\Vert} E\}}{(n_{x},0,n_{z})}{0}{0}{(0,0,0)}{(0,0,0)}
  \MOOJointRow{\{E\mathbin{\Vert} C_{2z}\}}{(-n_{x},0,n_{z})}{0}{0}{(0,0,0)}{(0,0,0)}
  \MOOJointRow{\{E\mathbin{\Vert} C_{4z}^{+}\}}{(0,n_{x},n_{z})}{0}{0}{(0,0,0)}{(0,0,0)}
  \MOOJointRow{\{E\mathbin{\Vert} C_{4z}^{-}\}}{(0,-n_{x},n_{z})}{0}{0}{(0,0,0)}{(0,0,0)}
  \MOOJointRow{\{E\mathbin{\Vert} C_{2y}\}}{(-n_{x},0,-n_{z})}{0}{0}{(0,0,0)}{(0,0,0)}
  \MOOJointRow{\{E\mathbin{\Vert} C_{2x}\}}{(n_{x},0,-n_{z})}{0}{0}{(0,0,0)}{(0,0,0)}
  \MOOJointRow{\{E\mathbin{\Vert} C_{2a}\}}{(0,n_{x},-n_{z})}{0}{0}{(0,0,0)}{(0,0,0)}
  \MOOJointRow{\{E\mathbin{\Vert} C_{2b}\}}{(0,-n_{x},-n_{z})}{0}{0}{(0,0,0)}{(0,0,0)}
}
\MOOJointClass{8}{f}{\(G_{f}=\bigl\{\)\(\{E\mathbin{\Vert} E\}\),\allowbreak{} \(\{E\mathbin{\Vert} I\}\),\allowbreak{} \(\{\Theta\mathbin{\Vert} E\}\),\allowbreak{} \(\{\Theta\mathbin{\Vert} I\}\),\allowbreak{} \(\{C_{2\perp}\Theta\mathbin{\Vert} C_{2b}\}\),\allowbreak{} \(\{C_{2\perp}\Theta\mathbin{\Vert} \sigma_{db}\}\),\allowbreak{} \(\{C_{2\perp}\mathbin{\Vert} C_{2b}\}\),\allowbreak{} \(\{C_{2\perp}\mathbin{\Vert} \sigma_{db}\}\)\(\bigr\}\)}{
  \MOOJointRow{\{E\mathbin{\Vert} E\}}{(n_{x},n_{x},n_{z})}{0}{0}{(0,0,0)}{(0,0,0)}
  \MOOJointRow{\{E\mathbin{\Vert} C_{2z}\}}{(-n_{x},-n_{x},n_{z})}{0}{0}{(0,0,0)}{(0,0,0)}
  \MOOJointRow{\{E\mathbin{\Vert} C_{4z}^{+}\}}{(-n_{x},n_{x},n_{z})}{0}{0}{(0,0,0)}{(0,0,0)}
  \MOOJointRow{\{E\mathbin{\Vert} C_{4z}^{-}\}}{(n_{x},-n_{x},n_{z})}{0}{0}{(0,0,0)}{(0,0,0)}
  \MOOJointRow{\{E\mathbin{\Vert} C_{2y}\}}{(-n_{x},n_{x},-n_{z})}{0}{0}{(0,0,0)}{(0,0,0)}
  \MOOJointRow{\{E\mathbin{\Vert} C_{2x}\}}{(n_{x},-n_{x},-n_{z})}{0}{0}{(0,0,0)}{(0,0,0)}
  \MOOJointRow{\{E\mathbin{\Vert} C_{2a}\}}{(n_{x},n_{x},-n_{z})}{0}{0}{(0,0,0)}{(0,0,0)}
  \MOOJointRow{\{E\mathbin{\Vert} C_{2b}\}}{(-n_{x},-n_{x},-n_{z})}{0}{0}{(0,0,0)}{(0,0,0)}
}
\MOOJointClass{16}{g}{\(G_{g}=\bigl\{\)\(\{E\mathbin{\Vert} E\}\),\allowbreak{} \(\{E\mathbin{\Vert} I\}\),\allowbreak{} \(\{\Theta\mathbin{\Vert} E\}\),\allowbreak{} \(\{\Theta\mathbin{\Vert} I\}\)\(\bigr\}\)}{
  \MOOJointRow{\{E\mathbin{\Vert} E\}}{(n_{x},n_{y},n_{z})}{0}{0}{(0,0,0)}{(0,0,0)}
  \MOOJointRow{\{E\mathbin{\Vert} C_{2z}\}}{(-n_{x},-n_{y},n_{z})}{0}{0}{(0,0,0)}{(0,0,0)}
  \MOOJointRow{\{E\mathbin{\Vert} C_{4z}^{+}\}}{(-n_{y},n_{x},n_{z})}{0}{0}{(0,0,0)}{(0,0,0)}
  \MOOJointRow{\{E\mathbin{\Vert} C_{4z}^{-}\}}{(n_{y},-n_{x},n_{z})}{0}{0}{(0,0,0)}{(0,0,0)}
  \MOOJointRow{\{E\mathbin{\Vert} C_{2y}\}}{(-n_{x},n_{y},-n_{z})}{0}{0}{(0,0,0)}{(0,0,0)}
  \MOOJointRow{\{E\mathbin{\Vert} C_{2x}\}}{(n_{x},-n_{y},-n_{z})}{0}{0}{(0,0,0)}{(0,0,0)}
  \MOOJointRow{\{E\mathbin{\Vert} C_{2a}\}}{(n_{y},n_{x},-n_{z})}{0}{0}{(0,0,0)}{(0,0,0)}
  \MOOJointRow{\{E\mathbin{\Vert} C_{2b}\}}{(-n_{y},-n_{x},-n_{z})}{0}{0}{(0,0,0)}{(0,0,0)}
  \MOOJointRow{\{C_{2\perp}\Theta\mathbin{\Vert} E\}}{(-n_{x},-n_{y},-n_{z})}{0}{0}{(0,0,0)}{(0,0,0)}
  \MOOJointRow{\{C_{2\perp}\Theta\mathbin{\Vert} C_{2z}\}}{(n_{x},n_{y},-n_{z})}{0}{0}{(0,0,0)}{(0,0,0)}
  \MOOJointRow{\{C_{2\perp}\Theta\mathbin{\Vert} C_{4z}^{+}\}}{(n_{y},-n_{x},-n_{z})}{0}{0}{(0,0,0)}{(0,0,0)}
  \MOOJointRow{\{C_{2\perp}\Theta\mathbin{\Vert} C_{4z}^{-}\}}{(-n_{y},n_{x},-n_{z})}{0}{0}{(0,0,0)}{(0,0,0)}
  \MOOJointRow{\{C_{2\perp}\Theta\mathbin{\Vert} C_{2y}\}}{(n_{x},-n_{y},n_{z})}{0}{0}{(0,0,0)}{(0,0,0)}
  \MOOJointRow{\{C_{2\perp}\Theta\mathbin{\Vert} C_{2x}\}}{(-n_{x},n_{y},n_{z})}{0}{0}{(0,0,0)}{(0,0,0)}
  \MOOJointRow{\{C_{2\perp}\Theta\mathbin{\Vert} C_{2a}\}}{(-n_{y},-n_{x},n_{z})}{0}{0}{(0,0,0)}{(0,0,0)}
  \MOOJointRow{\{C_{2\perp}\Theta\mathbin{\Vert} C_{2b}\}}{(n_{y},n_{x},n_{z})}{0}{0}{(0,0,0)}{(0,0,0)}
}
\MOOJointEndTable

\MOOJointTable{Wyckoff MOOs and tensorial forms for \mbox{\texttt{143.1.1.1.L}}, \mbox{\texttt{144.1.1.1.L}}, \mbox{\texttt{145.1.1.1.L}}, \mbox{\texttt{146.1.1.1.L}}}{tab:magnetic-orientation-081,tab:moo-responses-081}
\MOOJointClass{2}{a}{\(G_{a}=\bigl\{\)\(\{E\mathbin{\Vert} E\}\),\allowbreak{} \(\{E\mathbin{\Vert} C_{3}^{+}\}\),\allowbreak{} \(\{E\mathbin{\Vert} C_{3}^{-}\}\)\(\bigr\}\)}{
  \MOOJointRow{\{E\mathbin{\Vert} E\}}{(0,0,1)}{A}{B}{(0,0,P_{1})}{(0,0,M_{1})}
  \MOOJointRow{\{C_{2\perp}\Theta\mathbin{\Vert} E\}}{(0,0,-1)}{A}{-B}{(0,0,P_{1})}{(0,0,-M_{1})}
}
\MOOJointClass{6}{b}{\(G_{b}=\bigl\{\)\(\{E\mathbin{\Vert} E\}\)\(\bigr\}\)}{
  \MOOJointRow{\{E\mathbin{\Vert} E\}}{(n_{x},n_{y},n_{z})}{A}{B}{(P_{3},P_{2},P_{1})}{(M_{3},M_{2},M_{1})}
  \MOOJointRow{\{E\mathbin{\Vert} C_{3}^{+}\}}{(\frac{-n_{x}-\sqrt{3} n_{y}}{2},\frac{\sqrt{3} n_{x}-n_{y}}{2},n_{z})}{A}{B}{(\frac{-\sqrt{3} P_{2}-P_{3}}{2},\frac{-P_{2}+\sqrt{3} P_{3}}{2},P_{1})}{(\frac{-\sqrt{3} M_{2}-M_{3}}{2},\frac{-M_{2}+\sqrt{3} M_{3}}{2},M_{1})}
  \MOOJointRow{\{E\mathbin{\Vert} C_{3}^{-}\}}{(\frac{-n_{x}+\sqrt{3} n_{y}}{2},\frac{-\sqrt{3} n_{x}-n_{y}}{2},n_{z})}{A}{B}{(\frac{\sqrt{3} P_{2}-P_{3}}{2},\frac{-P_{2}-\sqrt{3} P_{3}}{2},P_{1})}{(\frac{\sqrt{3} M_{2}-M_{3}}{2},\frac{-M_{2}-\sqrt{3} M_{3}}{2},M_{1})}
  \MOOJointRow{\{C_{2\perp}\Theta\mathbin{\Vert} E\}}{(-n_{x},-n_{y},-n_{z})}{A}{-B}{(P_{3},P_{2},P_{1})}{(-M_{3},-M_{2},-M_{1})}
  \MOOJointRow{\{C_{2\perp}\Theta\mathbin{\Vert} C_{3}^{+}\}}{(\frac{n_{x}+\sqrt{3} n_{y}}{2},\frac{-\sqrt{3} n_{x}+n_{y}}{2},-n_{z})}{A}{-B}{(\frac{-\sqrt{3} P_{2}-P_{3}}{2},\frac{-P_{2}+\sqrt{3} P_{3}}{2},P_{1})}{(\frac{\sqrt{3} M_{2}+M_{3}}{2},\frac{M_{2}-\sqrt{3} M_{3}}{2},-M_{1})}
  \MOOJointRow{\{C_{2\perp}\Theta\mathbin{\Vert} C_{3}^{-}\}}{(\frac{n_{x}-\sqrt{3} n_{y}}{2},\frac{\sqrt{3} n_{x}+n_{y}}{2},-n_{z})}{A}{-B}{(\frac{\sqrt{3} P_{2}-P_{3}}{2},\frac{-P_{2}-\sqrt{3} P_{3}}{2},P_{1})}{(\frac{-\sqrt{3} M_{2}+M_{3}}{2},\frac{M_{2}+\sqrt{3} M_{3}}{2},-M_{1})}
}
\MOOJointEndTable

\MOOJointTable{Wyckoff MOOs and tensorial forms for \mbox{\texttt{143.2.1.1.L}}, \mbox{\texttt{144.2.1.1.L}}, \mbox{\texttt{145.2.1.1.L}}, \mbox{\texttt{146.2.1.1.L}}}{tab:magnetic-orientation-082,tab:moo-responses-082}
\MOOJointClass{2}{a}{\(G_{a}=\bigl\{\)\(\{E\mathbin{\Vert} E\}\),\allowbreak{} \(\{E\mathbin{\Vert} C_{3}^{+}\}\),\allowbreak{} \(\{E\mathbin{\Vert} C_{3}^{-}\}\),\allowbreak{} \(\{\Theta\mathbin{\Vert} E\}\),\allowbreak{} \(\{\Theta\mathbin{\Vert} C_{3}^{+}\}\),\allowbreak{} \(\{\Theta\mathbin{\Vert} C_{3}^{-}\}\)\(\bigr\}\)}{
  \MOOJointRow{\{E\mathbin{\Vert} E\}}{(0,0,1)}{A}{0}{(0,0,P_{1})}{(0,0,0)}
  \MOOJointRow{\{C_{2\perp}\Theta\mathbin{\Vert} E\}}{(0,0,-1)}{A}{0}{(0,0,P_{1})}{(0,0,0)}
}
\MOOJointClass{6}{b}{\(G_{b}=\bigl\{\)\(\{E\mathbin{\Vert} E\}\),\allowbreak{} \(\{\Theta\mathbin{\Vert} E\}\)\(\bigr\}\)}{
  \MOOJointRow{\{E\mathbin{\Vert} E\}}{(n_{x},n_{y},n_{z})}{A}{0}{(P_{3},P_{2},P_{1})}{(0,0,0)}
  \MOOJointRow{\{E\mathbin{\Vert} C_{3}^{+}\}}{(\frac{-n_{x}-\sqrt{3} n_{y}}{2},\frac{\sqrt{3} n_{x}-n_{y}}{2},n_{z})}{A}{0}{(\frac{-\sqrt{3} P_{2}-P_{3}}{2},\frac{-P_{2}+\sqrt{3} P_{3}}{2},P_{1})}{(0,0,0)}
  \MOOJointRow{\{E\mathbin{\Vert} C_{3}^{-}\}}{(\frac{-n_{x}+\sqrt{3} n_{y}}{2},\frac{-\sqrt{3} n_{x}-n_{y}}{2},n_{z})}{A}{0}{(\frac{\sqrt{3} P_{2}-P_{3}}{2},\frac{-P_{2}-\sqrt{3} P_{3}}{2},P_{1})}{(0,0,0)}
  \MOOJointRow{\{C_{2\perp}\Theta\mathbin{\Vert} E\}}{(-n_{x},-n_{y},-n_{z})}{A}{0}{(P_{3},P_{2},P_{1})}{(0,0,0)}
  \MOOJointRow{\{C_{2\perp}\Theta\mathbin{\Vert} C_{3}^{+}\}}{(\frac{n_{x}+\sqrt{3} n_{y}}{2},\frac{-\sqrt{3} n_{x}+n_{y}}{2},-n_{z})}{A}{0}{(\frac{-\sqrt{3} P_{2}-P_{3}}{2},\frac{-P_{2}+\sqrt{3} P_{3}}{2},P_{1})}{(0,0,0)}
  \MOOJointRow{\{C_{2\perp}\Theta\mathbin{\Vert} C_{3}^{-}\}}{(\frac{n_{x}-\sqrt{3} n_{y}}{2},\frac{\sqrt{3} n_{x}+n_{y}}{2},-n_{z})}{A}{0}{(\frac{\sqrt{3} P_{2}-P_{3}}{2},\frac{-P_{2}-\sqrt{3} P_{3}}{2},P_{1})}{(0,0,0)}
}
\MOOJointEndTable

\MOOJointTable{Wyckoff MOOs and tensorial forms for \mbox{\texttt{147.1.1.1.L}}, \mbox{\texttt{148.1.1.1.L}}}{tab:magnetic-orientation-083,tab:moo-responses-083}
\MOOJointClass{2}{a}{\(G_{a}=\bigl\{\)\(\{E\mathbin{\Vert} E\}\),\allowbreak{} \(\{E\mathbin{\Vert} C_{3}^{+}\}\),\allowbreak{} \(\{E\mathbin{\Vert} C_{3}^{-}\}\),\allowbreak{} \(\{E\mathbin{\Vert} I\}\),\allowbreak{} \(\{E\mathbin{\Vert} S_{6}^{-}\}\),\allowbreak{} \(\{E\mathbin{\Vert} S_{6}^{+}\}\)\(\bigr\}\)}{
  \MOOJointRow{\{E\mathbin{\Vert} E\}}{(0,0,1)}{0}{0}{(0,0,0)}{(0,0,M_{1})}
  \MOOJointRow{\{C_{2\perp}\Theta\mathbin{\Vert} E\}}{(0,0,-1)}{0}{0}{(0,0,0)}{(0,0,-M_{1})}
}
\MOOJointClass{6}{b}{\(G_{b}=\bigl\{\)\(\{E\mathbin{\Vert} E\}\),\allowbreak{} \(\{E\mathbin{\Vert} I\}\)\(\bigr\}\)}{
  \MOOJointRow{\{E\mathbin{\Vert} E\}}{(n_{x},n_{y},n_{z})}{0}{0}{(0,0,0)}{(M_{3},M_{2},M_{1})}
  \MOOJointRow{\{E\mathbin{\Vert} C_{3}^{+}\}}{(\frac{-n_{x}-\sqrt{3} n_{y}}{2},\frac{\sqrt{3} n_{x}-n_{y}}{2},n_{z})}{0}{0}{(0,0,0)}{(\frac{-\sqrt{3} M_{2}-M_{3}}{2},\frac{-M_{2}+\sqrt{3} M_{3}}{2},M_{1})}
  \MOOJointRow{\{E\mathbin{\Vert} C_{3}^{-}\}}{(\frac{-n_{x}+\sqrt{3} n_{y}}{2},\frac{-\sqrt{3} n_{x}-n_{y}}{2},n_{z})}{0}{0}{(0,0,0)}{(\frac{\sqrt{3} M_{2}-M_{3}}{2},\frac{-M_{2}-\sqrt{3} M_{3}}{2},M_{1})}
  \MOOJointRow{\{C_{2\perp}\Theta\mathbin{\Vert} E\}}{(-n_{x},-n_{y},-n_{z})}{0}{0}{(0,0,0)}{(-M_{3},-M_{2},-M_{1})}
  \MOOJointRow{\{C_{2\perp}\Theta\mathbin{\Vert} C_{3}^{+}\}}{(\frac{n_{x}+\sqrt{3} n_{y}}{2},\frac{-\sqrt{3} n_{x}+n_{y}}{2},-n_{z})}{0}{0}{(0,0,0)}{(\frac{\sqrt{3} M_{2}+M_{3}}{2},\frac{M_{2}-\sqrt{3} M_{3}}{2},-M_{1})}
  \MOOJointRow{\{C_{2\perp}\Theta\mathbin{\Vert} C_{3}^{-}\}}{(\frac{n_{x}-\sqrt{3} n_{y}}{2},\frac{\sqrt{3} n_{x}+n_{y}}{2},-n_{z})}{0}{0}{(0,0,0)}{(\frac{-\sqrt{3} M_{2}+M_{3}}{2},\frac{M_{2}+\sqrt{3} M_{3}}{2},-M_{1})}
}
\MOOJointEndTable

\MOOJointTable{Wyckoff MOOs and tensorial forms for \mbox{\texttt{147.1.2.1.L}}, \mbox{\texttt{148.1.2.1.L}}}{tab:magnetic-orientation-084,tab:moo-responses-084}
\MOOJointClass{2}{a}{\(G_{a}=\bigl\{\)\(\{E\mathbin{\Vert} E\}\),\allowbreak{} \(\{E\mathbin{\Vert} C_{3}^{+}\}\),\allowbreak{} \(\{E\mathbin{\Vert} C_{3}^{-}\}\),\allowbreak{} \(\{\Theta\mathbin{\Vert} I\}\),\allowbreak{} \(\{\Theta\mathbin{\Vert} S_{6}^{-}\}\),\allowbreak{} \(\{\Theta\mathbin{\Vert} S_{6}^{+}\}\)\(\bigr\}\)}{
  \MOOJointRow{\{E\mathbin{\Vert} E\}}{(0,0,1)}{0}{B}{(0,0,0)}{(0,0,0)}
  \MOOJointRow{\{C_{2\perp}\Theta\mathbin{\Vert} E\}}{(0,0,-1)}{0}{-B}{(0,0,0)}{(0,0,0)}
}
\MOOJointClass{6}{b}{\(G_{b}=\bigl\{\)\(\{E\mathbin{\Vert} E\}\),\allowbreak{} \(\{\Theta\mathbin{\Vert} I\}\)\(\bigr\}\)}{
  \MOOJointRow{\{E\mathbin{\Vert} E\}}{(n_{x},n_{y},n_{z})}{0}{B}{(0,0,0)}{(0,0,0)}
  \MOOJointRow{\{E\mathbin{\Vert} C_{3}^{+}\}}{(\frac{-n_{x}-\sqrt{3} n_{y}}{2},\frac{\sqrt{3} n_{x}-n_{y}}{2},n_{z})}{0}{B}{(0,0,0)}{(0,0,0)}
  \MOOJointRow{\{E\mathbin{\Vert} C_{3}^{-}\}}{(\frac{-n_{x}+\sqrt{3} n_{y}}{2},\frac{-\sqrt{3} n_{x}-n_{y}}{2},n_{z})}{0}{B}{(0,0,0)}{(0,0,0)}
  \MOOJointRow{\{C_{2\perp}\Theta\mathbin{\Vert} E\}}{(-n_{x},-n_{y},-n_{z})}{0}{-B}{(0,0,0)}{(0,0,0)}
  \MOOJointRow{\{C_{2\perp}\Theta\mathbin{\Vert} C_{3}^{+}\}}{(\frac{n_{x}+\sqrt{3} n_{y}}{2},\frac{-\sqrt{3} n_{x}+n_{y}}{2},-n_{z})}{0}{-B}{(0,0,0)}{(0,0,0)}
  \MOOJointRow{\{C_{2\perp}\Theta\mathbin{\Vert} C_{3}^{-}\}}{(\frac{n_{x}-\sqrt{3} n_{y}}{2},\frac{\sqrt{3} n_{x}+n_{y}}{2},-n_{z})}{0}{-B}{(0,0,0)}{(0,0,0)}
}
\MOOJointEndTable

\MOOJointTable{Wyckoff MOOs and tensorial forms for \mbox{\texttt{147.2.1.1.L}}, \mbox{\texttt{148.2.1.1.L}}}{tab:magnetic-orientation-085,tab:moo-responses-085}
\MOOJointClass{2}{a}{\(G_{a}=\bigl\{\)\(\{E\mathbin{\Vert} E\}\),\allowbreak{} \(\{E\mathbin{\Vert} C_{3}^{+}\}\),\allowbreak{} \(\{E\mathbin{\Vert} C_{3}^{-}\}\),\allowbreak{} \(\{E\mathbin{\Vert} I\}\),\allowbreak{} \(\{E\mathbin{\Vert} S_{6}^{-}\}\),\allowbreak{} \(\{E\mathbin{\Vert} S_{6}^{+}\}\),\allowbreak{} \(\{\Theta\mathbin{\Vert} E\}\),\allowbreak{} \(\{\Theta\mathbin{\Vert} C_{3}^{+}\}\),\allowbreak{} \(\{\Theta\mathbin{\Vert} C_{3}^{-}\}\),\allowbreak{} \(\{\Theta\mathbin{\Vert} I\}\),\allowbreak{} \(\{\Theta\mathbin{\Vert} S_{6}^{-}\}\),\allowbreak{} \(\{\Theta\mathbin{\Vert} S_{6}^{+}\}\)\(\bigr\}\)}{
  \MOOJointRow{\{E\mathbin{\Vert} E\}}{(0,0,1)}{0}{0}{(0,0,0)}{(0,0,0)}
  \MOOJointRow{\{C_{2\perp}\Theta\mathbin{\Vert} E\}}{(0,0,-1)}{0}{0}{(0,0,0)}{(0,0,0)}
}
\MOOJointClass{6}{b}{\(G_{b}=\bigl\{\)\(\{E\mathbin{\Vert} E\}\),\allowbreak{} \(\{E\mathbin{\Vert} I\}\),\allowbreak{} \(\{\Theta\mathbin{\Vert} E\}\),\allowbreak{} \(\{\Theta\mathbin{\Vert} I\}\)\(\bigr\}\)}{
  \MOOJointRow{\{E\mathbin{\Vert} E\}}{(n_{x},n_{y},n_{z})}{0}{0}{(0,0,0)}{(0,0,0)}
  \MOOJointRow{\{E\mathbin{\Vert} C_{3}^{+}\}}{(\frac{-n_{x}-\sqrt{3} n_{y}}{2},\frac{\sqrt{3} n_{x}-n_{y}}{2},n_{z})}{0}{0}{(0,0,0)}{(0,0,0)}
  \MOOJointRow{\{E\mathbin{\Vert} C_{3}^{-}\}}{(\frac{-n_{x}+\sqrt{3} n_{y}}{2},\frac{-\sqrt{3} n_{x}-n_{y}}{2},n_{z})}{0}{0}{(0,0,0)}{(0,0,0)}
  \MOOJointRow{\{C_{2\perp}\Theta\mathbin{\Vert} E\}}{(-n_{x},-n_{y},-n_{z})}{0}{0}{(0,0,0)}{(0,0,0)}
  \MOOJointRow{\{C_{2\perp}\Theta\mathbin{\Vert} C_{3}^{+}\}}{(\frac{n_{x}+\sqrt{3} n_{y}}{2},\frac{-\sqrt{3} n_{x}+n_{y}}{2},-n_{z})}{0}{0}{(0,0,0)}{(0,0,0)}
  \MOOJointRow{\{C_{2\perp}\Theta\mathbin{\Vert} C_{3}^{-}\}}{(\frac{n_{x}-\sqrt{3} n_{y}}{2},\frac{\sqrt{3} n_{x}+n_{y}}{2},-n_{z})}{0}{0}{(0,0,0)}{(0,0,0)}
}
\MOOJointEndTable

\MOOJointTable{Wyckoff MOOs and tensorial forms for \mbox{\texttt{149.1.1.1.L}}, \mbox{\texttt{151.1.1.1.L}}, \mbox{\texttt{153.1.1.1.L}}, \mbox{\texttt{155.1.1.1.L}}}{tab:magnetic-orientation-086,tab:magnetic-orientation-092,tab:moo-responses-086,tab:moo-responses-092}
\MOOJointClass{2}{a}{\(G_{a}=\bigl\{\)\(\{E\mathbin{\Vert} E\}\),\allowbreak{} \(\{E\mathbin{\Vert} C_{3}^{+}\}\),\allowbreak{} \(\{E\mathbin{\Vert} C_{3}^{-}\}\),\allowbreak{} \(\{C_{2\perp}\Theta\mathbin{\Vert} C_{23}^{'}\}\),\allowbreak{} \(\{C_{2\perp}\Theta\mathbin{\Vert} C_{2x}\}\),\allowbreak{} \(\{C_{2\perp}\Theta\mathbin{\Vert} C_{22}^{'}\}\)\(\bigr\}\)}{
  \MOOJointRow{\{E\mathbin{\Vert} E\}}{(0,0,1)}{A}{0}{(0,0,0)}{(0,0,M_{1})}
  \MOOJointRow{\{E\mathbin{\Vert} C_{23}^{'}\}}{(0,0,-1)}{A}{0}{(0,0,0)}{(0,0,-M_{1})}
}
\MOOJointClass{6}{b}{\(G_{b}=\bigl\{\)\(\{E\mathbin{\Vert} E\}\),\allowbreak{} \(\{E\mathbin{\Vert} C_{23}^{'}\}\)\(\bigr\}\)}{
  \MOOJointRow{\{E\mathbin{\Vert} E\}}{(1,\sqrt{3},0)}{A}{B}{(\frac{P_{1}}{\sqrt{3}},P_{1},0)}{(\frac{M_{1}}{\sqrt{3}},M_{1},0)}
  \MOOJointRow{\{E\mathbin{\Vert} C_{3}^{+}\}}{(-2,0,0)}{A}{B}{(\frac{-2 P_{1}}{\sqrt{3}},0,0)}{(\frac{-2 M_{1}}{\sqrt{3}},0,0)}
  \MOOJointRow{\{E\mathbin{\Vert} C_{3}^{-}\}}{(1,-\sqrt{3},0)}{A}{B}{(\frac{P_{1}}{\sqrt{3}},-P_{1},0)}{(\frac{M_{1}}{\sqrt{3}},-M_{1},0)}
  \MOOJointRow{\{C_{2\perp}\Theta\mathbin{\Vert} E\}}{(-1,-\sqrt{3},0)}{A}{-B}{(\frac{P_{1}}{\sqrt{3}},P_{1},0)}{(-\frac{M_{1}}{\sqrt{3}},-M_{1},0)}
  \MOOJointRow{\{C_{2\perp}\Theta\mathbin{\Vert} C_{3}^{+}\}}{(2,0,0)}{A}{-B}{(\frac{-2 P_{1}}{\sqrt{3}},0,0)}{(\frac{2 M_{1}}{\sqrt{3}},0,0)}
  \MOOJointRow{\{C_{2\perp}\Theta\mathbin{\Vert} C_{3}^{-}\}}{(-1,\sqrt{3},0)}{A}{-B}{(\frac{P_{1}}{\sqrt{3}},-P_{1},0)}{(-\frac{M_{1}}{\sqrt{3}},M_{1},0)}
}
\MOOJointClass{6}{c}{\(G_{c}=\bigl\{\)\(\{E\mathbin{\Vert} E\}\),\allowbreak{} \(\{C_{2\perp}\Theta\mathbin{\Vert} C_{23}^{'}\}\)\(\bigr\}\)}{
  \MOOJointRow{\{E\mathbin{\Vert} E\}}{(\sqrt{3} n_{x},-n_{x},n_{z})}{A}{0}{(\frac{P_{1}}{\sqrt{3}},P_{1},0)}{(-\sqrt{3} M_{2},M_{2},M_{1})}
  \MOOJointRow{\{E\mathbin{\Vert} C_{3}^{+}\}}{(0,2 n_{x},n_{z})}{A}{0}{(\frac{-2 P_{1}}{\sqrt{3}},0,0)}{(0,-2 M_{2},M_{1})}
  \MOOJointRow{\{E\mathbin{\Vert} C_{3}^{-}\}}{(-\sqrt{3} n_{x},-n_{x},n_{z})}{A}{0}{(\frac{P_{1}}{\sqrt{3}},-P_{1},0)}{(\sqrt{3} M_{2},M_{2},M_{1})}
  \MOOJointRow{\{E\mathbin{\Vert} C_{23}^{'}\}}{(-\sqrt{3} n_{x},n_{x},-n_{z})}{A}{0}{(\frac{P_{1}}{\sqrt{3}},P_{1},0)}{(\sqrt{3} M_{2},-M_{2},-M_{1})}
  \MOOJointRow{\{E\mathbin{\Vert} C_{2x}\}}{(\sqrt{3} n_{x},n_{x},-n_{z})}{A}{0}{(\frac{P_{1}}{\sqrt{3}},-P_{1},0)}{(-\sqrt{3} M_{2},-M_{2},-M_{1})}
  \MOOJointRow{\{E\mathbin{\Vert} C_{22}^{'}\}}{(0,-2 n_{x},-n_{z})}{A}{0}{(\frac{-2 P_{1}}{\sqrt{3}},0,0)}{(0,2 M_{2},-M_{1})}
}
\MOOJointClass{12}{d}{\(G_{d}=\bigl\{\)\(\{E\mathbin{\Vert} E\}\)\(\bigr\}\)}{
  \MOOJointRow{\{E\mathbin{\Vert} E\}}{(n_{x},n_{y},n_{z})}{A}{B}{(P_{3},P_{2},P_{1})}{(M_{3},M_{2},M_{1})}
  \MOOJointRow{\{E\mathbin{\Vert} C_{3}^{+}\}}{(\frac{-n_{x}-\sqrt{3} n_{y}}{2},\frac{\sqrt{3} n_{x}-n_{y}}{2},n_{z})}{A}{B}{(\frac{-\sqrt{3} P_{2}-P_{3}}{2},\frac{-P_{2}+\sqrt{3} P_{3}}{2},P_{1})}{(\frac{-\sqrt{3} M_{2}-M_{3}}{2},\frac{-M_{2}+\sqrt{3} M_{3}}{2},M_{1})}
  \MOOJointRow{\{E\mathbin{\Vert} C_{3}^{-}\}}{(\frac{-n_{x}+\sqrt{3} n_{y}}{2},\frac{-\sqrt{3} n_{x}-n_{y}}{2},n_{z})}{A}{B}{(\frac{\sqrt{3} P_{2}-P_{3}}{2},\frac{-P_{2}-\sqrt{3} P_{3}}{2},P_{1})}{(\frac{\sqrt{3} M_{2}-M_{3}}{2},\frac{-M_{2}-\sqrt{3} M_{3}}{2},M_{1})}
  \MOOJointRow{\{E\mathbin{\Vert} C_{23}^{'}\}}{(\frac{-n_{x}+\sqrt{3} n_{y}}{2},\frac{\sqrt{3} n_{x}+n_{y}}{2},-n_{z})}{A}{B}{(\frac{\sqrt{3} P_{2}-P_{3}}{2},\frac{P_{2}+\sqrt{3} P_{3}}{2},-P_{1})}{(\frac{\sqrt{3} M_{2}-M_{3}}{2},\frac{M_{2}+\sqrt{3} M_{3}}{2},-M_{1})}
  \MOOJointRow{\{E\mathbin{\Vert} C_{2x}\}}{(n_{x},-n_{y},-n_{z})}{A}{B}{(P_{3},-P_{2},-P_{1})}{(M_{3},-M_{2},-M_{1})}
  \MOOJointRow{\{E\mathbin{\Vert} C_{22}^{'}\}}{(\frac{-n_{x}-\sqrt{3} n_{y}}{2},\frac{-\sqrt{3} n_{x}+n_{y}}{2},-n_{z})}{A}{B}{(\frac{-\sqrt{3} P_{2}-P_{3}}{2},\frac{P_{2}-\sqrt{3} P_{3}}{2},-P_{1})}{(\frac{-\sqrt{3} M_{2}-M_{3}}{2},\frac{M_{2}-\sqrt{3} M_{3}}{2},-M_{1})}
  \MOOJointRow{\{C_{2\perp}\Theta\mathbin{\Vert} E\}}{(-n_{x},-n_{y},-n_{z})}{A}{-B}{(P_{3},P_{2},P_{1})}{(-M_{3},-M_{2},-M_{1})}
  \MOOJointRow{\{C_{2\perp}\Theta\mathbin{\Vert} C_{3}^{+}\}}{(\frac{n_{x}+\sqrt{3} n_{y}}{2},\frac{-\sqrt{3} n_{x}+n_{y}}{2},-n_{z})}{A}{-B}{(\frac{-\sqrt{3} P_{2}-P_{3}}{2},\frac{-P_{2}+\sqrt{3} P_{3}}{2},P_{1})}{(\frac{\sqrt{3} M_{2}+M_{3}}{2},\frac{M_{2}-\sqrt{3} M_{3}}{2},-M_{1})}
  \MOOJointRow{\{C_{2\perp}\Theta\mathbin{\Vert} C_{3}^{-}\}}{(\frac{n_{x}-\sqrt{3} n_{y}}{2},\frac{\sqrt{3} n_{x}+n_{y}}{2},-n_{z})}{A}{-B}{(\frac{\sqrt{3} P_{2}-P_{3}}{2},\frac{-P_{2}-\sqrt{3} P_{3}}{2},P_{1})}{(\frac{-\sqrt{3} M_{2}+M_{3}}{2},\frac{M_{2}+\sqrt{3} M_{3}}{2},-M_{1})}
  \MOOJointRow{\{C_{2\perp}\Theta\mathbin{\Vert} C_{23}^{'}\}}{(\frac{n_{x}-\sqrt{3} n_{y}}{2},\frac{-\sqrt{3} n_{x}-n_{y}}{2},n_{z})}{A}{-B}{(\frac{\sqrt{3} P_{2}-P_{3}}{2},\frac{P_{2}+\sqrt{3} P_{3}}{2},-P_{1})}{(\frac{-\sqrt{3} M_{2}+M_{3}}{2},\frac{-M_{2}-\sqrt{3} M_{3}}{2},M_{1})}
  \MOOJointRow{\{C_{2\perp}\Theta\mathbin{\Vert} C_{2x}\}}{(-n_{x},n_{y},n_{z})}{A}{-B}{(P_{3},-P_{2},-P_{1})}{(-M_{3},M_{2},M_{1})}
  \MOOJointRow{\{C_{2\perp}\Theta\mathbin{\Vert} C_{22}^{'}\}}{(\frac{n_{x}+\sqrt{3} n_{y}}{2},\frac{\sqrt{3} n_{x}-n_{y}}{2},n_{z})}{A}{-B}{(\frac{-\sqrt{3} P_{2}-P_{3}}{2},\frac{P_{2}-\sqrt{3} P_{3}}{2},-P_{1})}{(\frac{\sqrt{3} M_{2}+M_{3}}{2},\frac{-M_{2}+\sqrt{3} M_{3}}{2},M_{1})}
}
\MOOJointEndTable

\MOOJointTable{Wyckoff MOOs and tensorial forms for \mbox{\texttt{149.1.2.1.L}}, \mbox{\texttt{151.1.2.1.L}}, \mbox{\texttt{153.1.2.1.L}}, \mbox{\texttt{155.1.2.1.L}}}{tab:magnetic-orientation-087,tab:magnetic-orientation-093,tab:moo-responses-087,tab:moo-responses-093}
\MOOJointClass{2}{a}{\(G_{a}=\bigl\{\)\(\{E\mathbin{\Vert} E\}\),\allowbreak{} \(\{E\mathbin{\Vert} C_{3}^{+}\}\),\allowbreak{} \(\{E\mathbin{\Vert} C_{3}^{-}\}\),\allowbreak{} \(\{C_{2\perp}\mathbin{\Vert} C_{23}^{'}\}\),\allowbreak{} \(\{C_{2\perp}\mathbin{\Vert} C_{2x}\}\),\allowbreak{} \(\{C_{2\perp}\mathbin{\Vert} C_{22}^{'}\}\)\(\bigr\}\)}{
  \MOOJointRow{\{E\mathbin{\Vert} E\}}{(0,0,1)}{A}{B}{(0,0,0)}{(0,0,0)}
  \MOOJointRow{\{\Theta\mathbin{\Vert} C_{23}^{'}\}}{(0,0,-1)}{A}{-B}{(0,0,0)}{(0,0,0)}
}
\MOOJointClass{6}{b}{\(G_{b}=\bigl\{\)\(\{E\mathbin{\Vert} E\}\),\allowbreak{} \(\{\Theta\mathbin{\Vert} C_{23}^{'}\}\)\(\bigr\}\)}{
  \MOOJointRow{\{E\mathbin{\Vert} E\}}{(1,\sqrt{3},0)}{A}{0}{(\frac{P_{1}}{\sqrt{3}},P_{1},0)}{(-\sqrt{3} M_{2},M_{2},M_{1})}
  \MOOJointRow{\{E\mathbin{\Vert} C_{3}^{+}\}}{(-2,0,0)}{A}{0}{(\frac{-2 P_{1}}{\sqrt{3}},0,0)}{(0,-2 M_{2},M_{1})}
  \MOOJointRow{\{E\mathbin{\Vert} C_{3}^{-}\}}{(1,-\sqrt{3},0)}{A}{0}{(\frac{P_{1}}{\sqrt{3}},-P_{1},0)}{(\sqrt{3} M_{2},M_{2},M_{1})}
  \MOOJointRow{\{C_{2\perp}\Theta\mathbin{\Vert} E\}}{(-1,-\sqrt{3},0)}{A}{0}{(\frac{P_{1}}{\sqrt{3}},P_{1},0)}{(\sqrt{3} M_{2},-M_{2},-M_{1})}
  \MOOJointRow{\{C_{2\perp}\Theta\mathbin{\Vert} C_{3}^{+}\}}{(2,0,0)}{A}{0}{(\frac{-2 P_{1}}{\sqrt{3}},0,0)}{(0,2 M_{2},-M_{1})}
  \MOOJointRow{\{C_{2\perp}\Theta\mathbin{\Vert} C_{3}^{-}\}}{(-1,\sqrt{3},0)}{A}{0}{(\frac{P_{1}}{\sqrt{3}},-P_{1},0)}{(-\sqrt{3} M_{2},-M_{2},-M_{1})}
}
\MOOJointClass{6}{c}{\(G_{c}=\bigl\{\)\(\{E\mathbin{\Vert} E\}\),\allowbreak{} \(\{C_{2\perp}\mathbin{\Vert} C_{23}^{'}\}\)\(\bigr\}\)}{
  \MOOJointRow{\{E\mathbin{\Vert} E\}}{(\sqrt{3} n_{x},-n_{x},n_{z})}{A}{B}{(\frac{P_{1}}{\sqrt{3}},P_{1},0)}{(\frac{M_{1}}{\sqrt{3}},M_{1},0)}
  \MOOJointRow{\{E\mathbin{\Vert} C_{3}^{+}\}}{(0,2 n_{x},n_{z})}{A}{B}{(\frac{-2 P_{1}}{\sqrt{3}},0,0)}{(\frac{-2 M_{1}}{\sqrt{3}},0,0)}
  \MOOJointRow{\{E\mathbin{\Vert} C_{3}^{-}\}}{(-\sqrt{3} n_{x},-n_{x},n_{z})}{A}{B}{(\frac{P_{1}}{\sqrt{3}},-P_{1},0)}{(\frac{M_{1}}{\sqrt{3}},-M_{1},0)}
  \MOOJointRow{\{\Theta\mathbin{\Vert} C_{23}^{'}\}}{(-\sqrt{3} n_{x},n_{x},-n_{z})}{A}{-B}{(\frac{P_{1}}{\sqrt{3}},P_{1},0)}{(-\frac{M_{1}}{\sqrt{3}},-M_{1},0)}
  \MOOJointRow{\{\Theta\mathbin{\Vert} C_{2x}\}}{(\sqrt{3} n_{x},n_{x},-n_{z})}{A}{-B}{(\frac{P_{1}}{\sqrt{3}},-P_{1},0)}{(-\frac{M_{1}}{\sqrt{3}},M_{1},0)}
  \MOOJointRow{\{\Theta\mathbin{\Vert} C_{22}^{'}\}}{(0,-2 n_{x},-n_{z})}{A}{-B}{(\frac{-2 P_{1}}{\sqrt{3}},0,0)}{(\frac{2 M_{1}}{\sqrt{3}},0,0)}
}
\MOOJointClass{12}{d}{\(G_{d}=\bigl\{\)\(\{E\mathbin{\Vert} E\}\)\(\bigr\}\)}{
  \MOOJointRow{\{E\mathbin{\Vert} E\}}{(n_{x},n_{y},n_{z})}{A}{B}{(P_{3},P_{2},P_{1})}{(M_{3},M_{2},M_{1})}
  \MOOJointRow{\{E\mathbin{\Vert} C_{3}^{+}\}}{(\frac{-n_{x}-\sqrt{3} n_{y}}{2},\frac{\sqrt{3} n_{x}-n_{y}}{2},n_{z})}{A}{B}{(\frac{-\sqrt{3} P_{2}-P_{3}}{2},\frac{-P_{2}+\sqrt{3} P_{3}}{2},P_{1})}{(\frac{-\sqrt{3} M_{2}-M_{3}}{2},\frac{-M_{2}+\sqrt{3} M_{3}}{2},M_{1})}
  \MOOJointRow{\{E\mathbin{\Vert} C_{3}^{-}\}}{(\frac{-n_{x}+\sqrt{3} n_{y}}{2},\frac{-\sqrt{3} n_{x}-n_{y}}{2},n_{z})}{A}{B}{(\frac{\sqrt{3} P_{2}-P_{3}}{2},\frac{-P_{2}-\sqrt{3} P_{3}}{2},P_{1})}{(\frac{\sqrt{3} M_{2}-M_{3}}{2},\frac{-M_{2}-\sqrt{3} M_{3}}{2},M_{1})}
  \MOOJointRow{\{\Theta\mathbin{\Vert} C_{23}^{'}\}}{(\frac{-n_{x}+\sqrt{3} n_{y}}{2},\frac{\sqrt{3} n_{x}+n_{y}}{2},-n_{z})}{A}{-B}{(\frac{\sqrt{3} P_{2}-P_{3}}{2},\frac{P_{2}+\sqrt{3} P_{3}}{2},-P_{1})}{(\frac{-\sqrt{3} M_{2}+M_{3}}{2},\frac{-M_{2}-\sqrt{3} M_{3}}{2},M_{1})}
  \MOOJointRow{\{\Theta\mathbin{\Vert} C_{2x}\}}{(n_{x},-n_{y},-n_{z})}{A}{-B}{(P_{3},-P_{2},-P_{1})}{(-M_{3},M_{2},M_{1})}
  \MOOJointRow{\{\Theta\mathbin{\Vert} C_{22}^{'}\}}{(\frac{-n_{x}-\sqrt{3} n_{y}}{2},\frac{-\sqrt{3} n_{x}+n_{y}}{2},-n_{z})}{A}{-B}{(\frac{-\sqrt{3} P_{2}-P_{3}}{2},\frac{P_{2}-\sqrt{3} P_{3}}{2},-P_{1})}{(\frac{\sqrt{3} M_{2}+M_{3}}{2},\frac{-M_{2}+\sqrt{3} M_{3}}{2},M_{1})}
  \MOOJointRow{\{C_{2\perp}\Theta\mathbin{\Vert} E\}}{(-n_{x},-n_{y},-n_{z})}{A}{-B}{(P_{3},P_{2},P_{1})}{(-M_{3},-M_{2},-M_{1})}
  \MOOJointRow{\{C_{2\perp}\Theta\mathbin{\Vert} C_{3}^{+}\}}{(\frac{n_{x}+\sqrt{3} n_{y}}{2},\frac{-\sqrt{3} n_{x}+n_{y}}{2},-n_{z})}{A}{-B}{(\frac{-\sqrt{3} P_{2}-P_{3}}{2},\frac{-P_{2}+\sqrt{3} P_{3}}{2},P_{1})}{(\frac{\sqrt{3} M_{2}+M_{3}}{2},\frac{M_{2}-\sqrt{3} M_{3}}{2},-M_{1})}
  \MOOJointRow{\{C_{2\perp}\Theta\mathbin{\Vert} C_{3}^{-}\}}{(\frac{n_{x}-\sqrt{3} n_{y}}{2},\frac{\sqrt{3} n_{x}+n_{y}}{2},-n_{z})}{A}{-B}{(\frac{\sqrt{3} P_{2}-P_{3}}{2},\frac{-P_{2}-\sqrt{3} P_{3}}{2},P_{1})}{(\frac{-\sqrt{3} M_{2}+M_{3}}{2},\frac{M_{2}+\sqrt{3} M_{3}}{2},-M_{1})}
  \MOOJointRow{\{C_{2\perp}\mathbin{\Vert} C_{23}^{'}\}}{(\frac{n_{x}-\sqrt{3} n_{y}}{2},\frac{-\sqrt{3} n_{x}-n_{y}}{2},n_{z})}{A}{B}{(\frac{\sqrt{3} P_{2}-P_{3}}{2},\frac{P_{2}+\sqrt{3} P_{3}}{2},-P_{1})}{(\frac{\sqrt{3} M_{2}-M_{3}}{2},\frac{M_{2}+\sqrt{3} M_{3}}{2},-M_{1})}
  \MOOJointRow{\{C_{2\perp}\mathbin{\Vert} C_{2x}\}}{(-n_{x},n_{y},n_{z})}{A}{B}{(P_{3},-P_{2},-P_{1})}{(M_{3},-M_{2},-M_{1})}
  \MOOJointRow{\{C_{2\perp}\mathbin{\Vert} C_{22}^{'}\}}{(\frac{n_{x}+\sqrt{3} n_{y}}{2},\frac{\sqrt{3} n_{x}-n_{y}}{2},n_{z})}{A}{B}{(\frac{-\sqrt{3} P_{2}-P_{3}}{2},\frac{P_{2}-\sqrt{3} P_{3}}{2},-P_{1})}{(\frac{-\sqrt{3} M_{2}-M_{3}}{2},\frac{M_{2}-\sqrt{3} M_{3}}{2},-M_{1})}
}
\MOOJointEndTable

\MOOJointTable{Wyckoff MOOs and tensorial forms for \mbox{\texttt{149.2.1.1.L}}, \mbox{\texttt{151.2.1.1.L}}, \mbox{\texttt{153.2.1.1.L}}, \mbox{\texttt{155.2.1.1.L}}}{tab:magnetic-orientation-088,tab:magnetic-orientation-094,tab:moo-responses-088,tab:moo-responses-094}
\MOOJointClass{2}{a}{\(G_{a}=\bigl\{\)\(\{E\mathbin{\Vert} E\}\),\allowbreak{} \(\{E\mathbin{\Vert} C_{3}^{+}\}\),\allowbreak{} \(\{E\mathbin{\Vert} C_{3}^{-}\}\),\allowbreak{} \(\{\Theta\mathbin{\Vert} E\}\),\allowbreak{} \(\{\Theta\mathbin{\Vert} C_{3}^{+}\}\),\allowbreak{} \(\{\Theta\mathbin{\Vert} C_{3}^{-}\}\),\allowbreak{} \(\{C_{2\perp}\Theta\mathbin{\Vert} C_{23}^{'}\}\),\allowbreak{} \(\{C_{2\perp}\Theta\mathbin{\Vert} C_{2x}\}\),\allowbreak{} \(\{C_{2\perp}\Theta\mathbin{\Vert} C_{22}^{'}\}\),\allowbreak{} \(\{C_{2\perp}\mathbin{\Vert} C_{23}^{'}\}\),\allowbreak{} \(\{C_{2\perp}\mathbin{\Vert} C_{2x}\}\),\allowbreak{} \(\{C_{2\perp}\mathbin{\Vert} C_{22}^{'}\}\)\(\bigr\}\)}{
  \MOOJointRow{\{E\mathbin{\Vert} E\}}{(0,0,1)}{A}{0}{(0,0,0)}{(0,0,0)}
  \MOOJointRow{\{E\mathbin{\Vert} C_{23}^{'}\}}{(0,0,-1)}{A}{0}{(0,0,0)}{(0,0,0)}
}
\MOOJointClass{6}{b}{\(G_{b}=\bigl\{\)\(\{E\mathbin{\Vert} E\}\),\allowbreak{} \(\{E\mathbin{\Vert} C_{23}^{'}\}\),\allowbreak{} \(\{\Theta\mathbin{\Vert} E\}\),\allowbreak{} \(\{\Theta\mathbin{\Vert} C_{23}^{'}\}\)\(\bigr\}\)}{
  \MOOJointRow{\{E\mathbin{\Vert} E\}}{(1,\sqrt{3},0)}{A}{0}{(\frac{P_{1}}{\sqrt{3}},P_{1},0)}{(0,0,0)}
  \MOOJointRow{\{E\mathbin{\Vert} C_{3}^{+}\}}{(-2,0,0)}{A}{0}{(\frac{-2 P_{1}}{\sqrt{3}},0,0)}{(0,0,0)}
  \MOOJointRow{\{E\mathbin{\Vert} C_{3}^{-}\}}{(1,-\sqrt{3},0)}{A}{0}{(\frac{P_{1}}{\sqrt{3}},-P_{1},0)}{(0,0,0)}
  \MOOJointRow{\{C_{2\perp}\Theta\mathbin{\Vert} E\}}{(-1,-\sqrt{3},0)}{A}{0}{(\frac{P_{1}}{\sqrt{3}},P_{1},0)}{(0,0,0)}
  \MOOJointRow{\{C_{2\perp}\Theta\mathbin{\Vert} C_{3}^{+}\}}{(2,0,0)}{A}{0}{(\frac{-2 P_{1}}{\sqrt{3}},0,0)}{(0,0,0)}
  \MOOJointRow{\{C_{2\perp}\Theta\mathbin{\Vert} C_{3}^{-}\}}{(-1,\sqrt{3},0)}{A}{0}{(\frac{P_{1}}{\sqrt{3}},-P_{1},0)}{(0,0,0)}
}
\MOOJointClass{6}{c}{\(G_{c}=\bigl\{\)\(\{E\mathbin{\Vert} E\}\),\allowbreak{} \(\{\Theta\mathbin{\Vert} E\}\),\allowbreak{} \(\{C_{2\perp}\Theta\mathbin{\Vert} C_{23}^{'}\}\),\allowbreak{} \(\{C_{2\perp}\mathbin{\Vert} C_{23}^{'}\}\)\(\bigr\}\)}{
  \MOOJointRow{\{E\mathbin{\Vert} E\}}{(\sqrt{3} n_{x},-n_{x},n_{z})}{A}{0}{(\frac{P_{1}}{\sqrt{3}},P_{1},0)}{(0,0,0)}
  \MOOJointRow{\{E\mathbin{\Vert} C_{3}^{+}\}}{(0,2 n_{x},n_{z})}{A}{0}{(\frac{-2 P_{1}}{\sqrt{3}},0,0)}{(0,0,0)}
  \MOOJointRow{\{E\mathbin{\Vert} C_{3}^{-}\}}{(-\sqrt{3} n_{x},-n_{x},n_{z})}{A}{0}{(\frac{P_{1}}{\sqrt{3}},-P_{1},0)}{(0,0,0)}
  \MOOJointRow{\{E\mathbin{\Vert} C_{23}^{'}\}}{(-\sqrt{3} n_{x},n_{x},-n_{z})}{A}{0}{(\frac{P_{1}}{\sqrt{3}},P_{1},0)}{(0,0,0)}
  \MOOJointRow{\{E\mathbin{\Vert} C_{2x}\}}{(\sqrt{3} n_{x},n_{x},-n_{z})}{A}{0}{(\frac{P_{1}}{\sqrt{3}},-P_{1},0)}{(0,0,0)}
  \MOOJointRow{\{E\mathbin{\Vert} C_{22}^{'}\}}{(0,-2 n_{x},-n_{z})}{A}{0}{(\frac{-2 P_{1}}{\sqrt{3}},0,0)}{(0,0,0)}
}
\MOOJointClass{12}{d}{\(G_{d}=\bigl\{\)\(\{E\mathbin{\Vert} E\}\),\allowbreak{} \(\{\Theta\mathbin{\Vert} E\}\)\(\bigr\}\)}{
  \MOOJointRow{\{E\mathbin{\Vert} E\}}{(n_{x},n_{y},n_{z})}{A}{0}{(P_{3},P_{2},P_{1})}{(0,0,0)}
  \MOOJointRow{\{E\mathbin{\Vert} C_{3}^{+}\}}{(\frac{-n_{x}-\sqrt{3} n_{y}}{2},\frac{\sqrt{3} n_{x}-n_{y}}{2},n_{z})}{A}{0}{(\frac{-\sqrt{3} P_{2}-P_{3}}{2},\frac{-P_{2}+\sqrt{3} P_{3}}{2},P_{1})}{(0,0,0)}
  \MOOJointRow{\{E\mathbin{\Vert} C_{3}^{-}\}}{(\frac{-n_{x}+\sqrt{3} n_{y}}{2},\frac{-\sqrt{3} n_{x}-n_{y}}{2},n_{z})}{A}{0}{(\frac{\sqrt{3} P_{2}-P_{3}}{2},\frac{-P_{2}-\sqrt{3} P_{3}}{2},P_{1})}{(0,0,0)}
  \MOOJointRow{\{E\mathbin{\Vert} C_{23}^{'}\}}{(\frac{-n_{x}+\sqrt{3} n_{y}}{2},\frac{\sqrt{3} n_{x}+n_{y}}{2},-n_{z})}{A}{0}{(\frac{\sqrt{3} P_{2}-P_{3}}{2},\frac{P_{2}+\sqrt{3} P_{3}}{2},-P_{1})}{(0,0,0)}
  \MOOJointRow{\{E\mathbin{\Vert} C_{2x}\}}{(n_{x},-n_{y},-n_{z})}{A}{0}{(P_{3},-P_{2},-P_{1})}{(0,0,0)}
  \MOOJointRow{\{E\mathbin{\Vert} C_{22}^{'}\}}{(\frac{-n_{x}-\sqrt{3} n_{y}}{2},\frac{-\sqrt{3} n_{x}+n_{y}}{2},-n_{z})}{A}{0}{(\frac{-\sqrt{3} P_{2}-P_{3}}{2},\frac{P_{2}-\sqrt{3} P_{3}}{2},-P_{1})}{(0,0,0)}
  \MOOJointRow{\{C_{2\perp}\Theta\mathbin{\Vert} E\}}{(-n_{x},-n_{y},-n_{z})}{A}{0}{(P_{3},P_{2},P_{1})}{(0,0,0)}
  \MOOJointRow{\{C_{2\perp}\Theta\mathbin{\Vert} C_{3}^{+}\}}{(\frac{n_{x}+\sqrt{3} n_{y}}{2},\frac{-\sqrt{3} n_{x}+n_{y}}{2},-n_{z})}{A}{0}{(\frac{-\sqrt{3} P_{2}-P_{3}}{2},\frac{-P_{2}+\sqrt{3} P_{3}}{2},P_{1})}{(0,0,0)}
  \MOOJointRow{\{C_{2\perp}\Theta\mathbin{\Vert} C_{3}^{-}\}}{(\frac{n_{x}-\sqrt{3} n_{y}}{2},\frac{\sqrt{3} n_{x}+n_{y}}{2},-n_{z})}{A}{0}{(\frac{\sqrt{3} P_{2}-P_{3}}{2},\frac{-P_{2}-\sqrt{3} P_{3}}{2},P_{1})}{(0,0,0)}
  \MOOJointRow{\{C_{2\perp}\Theta\mathbin{\Vert} C_{23}^{'}\}}{(\frac{n_{x}-\sqrt{3} n_{y}}{2},\frac{-\sqrt{3} n_{x}-n_{y}}{2},n_{z})}{A}{0}{(\frac{\sqrt{3} P_{2}-P_{3}}{2},\frac{P_{2}+\sqrt{3} P_{3}}{2},-P_{1})}{(0,0,0)}
  \MOOJointRow{\{C_{2\perp}\Theta\mathbin{\Vert} C_{2x}\}}{(-n_{x},n_{y},n_{z})}{A}{0}{(P_{3},-P_{2},-P_{1})}{(0,0,0)}
  \MOOJointRow{\{C_{2\perp}\Theta\mathbin{\Vert} C_{22}^{'}\}}{(\frac{n_{x}+\sqrt{3} n_{y}}{2},\frac{\sqrt{3} n_{x}-n_{y}}{2},n_{z})}{A}{0}{(\frac{-\sqrt{3} P_{2}-P_{3}}{2},\frac{P_{2}-\sqrt{3} P_{3}}{2},-P_{1})}{(0,0,0)}
}
\MOOJointEndTable

\MOOJointTable{Wyckoff MOOs and tensorial forms for \mbox{\texttt{150.1.1.1.L}}, \mbox{\texttt{152.1.1.1.L}}, \mbox{\texttt{154.1.1.1.L}}}{tab:magnetic-orientation-089,tab:moo-responses-089}
\MOOJointClass{2}{a}{\(G_{a}=\bigl\{\)\(\{E\mathbin{\Vert} E\}\),\allowbreak{} \(\{E\mathbin{\Vert} C_{3}^{+}\}\),\allowbreak{} \(\{E\mathbin{\Vert} C_{3}^{-}\}\),\allowbreak{} \(\{C_{2\perp}\Theta\mathbin{\Vert} C_{23}^{''}\}\),\allowbreak{} \(\{C_{2\perp}\Theta\mathbin{\Vert} C_{2y}\}\),\allowbreak{} \(\{C_{2\perp}\Theta\mathbin{\Vert} C_{22}^{''}\}\)\(\bigr\}\)}{
  \MOOJointRow{\{E\mathbin{\Vert} E\}}{(0,0,1)}{A}{0}{(0,0,0)}{(0,0,M_{1})}
  \MOOJointRow{\{E\mathbin{\Vert} C_{23}^{''}\}}{(0,0,-1)}{A}{0}{(0,0,0)}{(0,0,-M_{1})}
}
\MOOJointClass{6}{b}{\(G_{b}=\bigl\{\)\(\{E\mathbin{\Vert} E\}\),\allowbreak{} \(\{E\mathbin{\Vert} C_{23}^{''}\}\)\(\bigr\}\)}{
  \MOOJointRow{\{E\mathbin{\Vert} E\}}{(\sqrt{3},-1,0)}{A}{B}{(-\sqrt{3} P_{1},P_{1},0)}{(-\sqrt{3} M_{1},M_{1},0)}
  \MOOJointRow{\{E\mathbin{\Vert} C_{3}^{+}\}}{(0,2,0)}{A}{B}{(0,-2 P_{1},0)}{(0,-2 M_{1},0)}
  \MOOJointRow{\{E\mathbin{\Vert} C_{3}^{-}\}}{(-\sqrt{3},-1,0)}{A}{B}{(\sqrt{3} P_{1},P_{1},0)}{(\sqrt{3} M_{1},M_{1},0)}
  \MOOJointRow{\{C_{2\perp}\Theta\mathbin{\Vert} E\}}{(-\sqrt{3},1,0)}{A}{-B}{(-\sqrt{3} P_{1},P_{1},0)}{(\sqrt{3} M_{1},-M_{1},0)}
  \MOOJointRow{\{C_{2\perp}\Theta\mathbin{\Vert} C_{3}^{+}\}}{(0,-2,0)}{A}{-B}{(0,-2 P_{1},0)}{(0,2 M_{1},0)}
  \MOOJointRow{\{C_{2\perp}\Theta\mathbin{\Vert} C_{3}^{-}\}}{(\sqrt{3},1,0)}{A}{-B}{(\sqrt{3} P_{1},P_{1},0)}{(-\sqrt{3} M_{1},-M_{1},0)}
}
\MOOJointClass{6}{c}{\(G_{c}=\bigl\{\)\(\{E\mathbin{\Vert} E\}\),\allowbreak{} \(\{C_{2\perp}\Theta\mathbin{\Vert} C_{23}^{''}\}\)\(\bigr\}\)}{
  \MOOJointRow{\{E\mathbin{\Vert} E\}}{(n_{x},\sqrt{3} n_{x},n_{z})}{A}{0}{(-\sqrt{3} P_{1},P_{1},0)}{(\frac{M_{2}}{\sqrt{3}},M_{2},M_{1})}
  \MOOJointRow{\{E\mathbin{\Vert} C_{3}^{+}\}}{(-2 n_{x},0,n_{z})}{A}{0}{(0,-2 P_{1},0)}{(\frac{-2 M_{2}}{\sqrt{3}},0,M_{1})}
  \MOOJointRow{\{E\mathbin{\Vert} C_{3}^{-}\}}{(n_{x},-\sqrt{3} n_{x},n_{z})}{A}{0}{(\sqrt{3} P_{1},P_{1},0)}{(\frac{M_{2}}{\sqrt{3}},-M_{2},M_{1})}
  \MOOJointRow{\{E\mathbin{\Vert} C_{23}^{''}\}}{(-n_{x},-\sqrt{3} n_{x},-n_{z})}{A}{0}{(-\sqrt{3} P_{1},P_{1},0)}{(-\frac{M_{2}}{\sqrt{3}},-M_{2},-M_{1})}
  \MOOJointRow{\{E\mathbin{\Vert} C_{2y}\}}{(-n_{x},\sqrt{3} n_{x},-n_{z})}{A}{0}{(\sqrt{3} P_{1},P_{1},0)}{(-\frac{M_{2}}{\sqrt{3}},M_{2},-M_{1})}
  \MOOJointRow{\{E\mathbin{\Vert} C_{22}^{''}\}}{(2 n_{x},0,-n_{z})}{A}{0}{(0,-2 P_{1},0)}{(\frac{2 M_{2}}{\sqrt{3}},0,-M_{1})}
}
\MOOJointClass{12}{d}{\(G_{d}=\bigl\{\)\(\{E\mathbin{\Vert} E\}\)\(\bigr\}\)}{
  \MOOJointRow{\{E\mathbin{\Vert} E\}}{(n_{x},n_{y},n_{z})}{A}{B}{(P_{3},P_{2},P_{1})}{(M_{3},M_{2},M_{1})}
  \MOOJointRow{\{E\mathbin{\Vert} C_{3}^{+}\}}{(\frac{-n_{x}-\sqrt{3} n_{y}}{2},\frac{\sqrt{3} n_{x}-n_{y}}{2},n_{z})}{A}{B}{(\frac{-\sqrt{3} P_{2}-P_{3}}{2},\frac{-P_{2}+\sqrt{3} P_{3}}{2},P_{1})}{(\frac{-\sqrt{3} M_{2}-M_{3}}{2},\frac{-M_{2}+\sqrt{3} M_{3}}{2},M_{1})}
  \MOOJointRow{\{E\mathbin{\Vert} C_{3}^{-}\}}{(\frac{-n_{x}+\sqrt{3} n_{y}}{2},\frac{-\sqrt{3} n_{x}-n_{y}}{2},n_{z})}{A}{B}{(\frac{\sqrt{3} P_{2}-P_{3}}{2},\frac{-P_{2}-\sqrt{3} P_{3}}{2},P_{1})}{(\frac{\sqrt{3} M_{2}-M_{3}}{2},\frac{-M_{2}-\sqrt{3} M_{3}}{2},M_{1})}
  \MOOJointRow{\{E\mathbin{\Vert} C_{23}^{''}\}}{(\frac{n_{x}-\sqrt{3} n_{y}}{2},\frac{-\sqrt{3} n_{x}-n_{y}}{2},-n_{z})}{A}{B}{(\frac{-\sqrt{3} P_{2}+P_{3}}{2},\frac{-P_{2}-\sqrt{3} P_{3}}{2},-P_{1})}{(\frac{-\sqrt{3} M_{2}+M_{3}}{2},\frac{-M_{2}-\sqrt{3} M_{3}}{2},-M_{1})}
  \MOOJointRow{\{E\mathbin{\Vert} C_{2y}\}}{(-n_{x},n_{y},-n_{z})}{A}{B}{(-P_{3},P_{2},-P_{1})}{(-M_{3},M_{2},-M_{1})}
  \MOOJointRow{\{E\mathbin{\Vert} C_{22}^{''}\}}{(\frac{n_{x}+\sqrt{3} n_{y}}{2},\frac{\sqrt{3} n_{x}-n_{y}}{2},-n_{z})}{A}{B}{(\frac{\sqrt{3} P_{2}+P_{3}}{2},\frac{-P_{2}+\sqrt{3} P_{3}}{2},-P_{1})}{(\frac{\sqrt{3} M_{2}+M_{3}}{2},\frac{-M_{2}+\sqrt{3} M_{3}}{2},-M_{1})}
  \MOOJointRow{\{C_{2\perp}\Theta\mathbin{\Vert} E\}}{(-n_{x},-n_{y},-n_{z})}{A}{-B}{(P_{3},P_{2},P_{1})}{(-M_{3},-M_{2},-M_{1})}
  \MOOJointRow{\{C_{2\perp}\Theta\mathbin{\Vert} C_{3}^{+}\}}{(\frac{n_{x}+\sqrt{3} n_{y}}{2},\frac{-\sqrt{3} n_{x}+n_{y}}{2},-n_{z})}{A}{-B}{(\frac{-\sqrt{3} P_{2}-P_{3}}{2},\frac{-P_{2}+\sqrt{3} P_{3}}{2},P_{1})}{(\frac{\sqrt{3} M_{2}+M_{3}}{2},\frac{M_{2}-\sqrt{3} M_{3}}{2},-M_{1})}
  \MOOJointRow{\{C_{2\perp}\Theta\mathbin{\Vert} C_{3}^{-}\}}{(\frac{n_{x}-\sqrt{3} n_{y}}{2},\frac{\sqrt{3} n_{x}+n_{y}}{2},-n_{z})}{A}{-B}{(\frac{\sqrt{3} P_{2}-P_{3}}{2},\frac{-P_{2}-\sqrt{3} P_{3}}{2},P_{1})}{(\frac{-\sqrt{3} M_{2}+M_{3}}{2},\frac{M_{2}+\sqrt{3} M_{3}}{2},-M_{1})}
  \MOOJointRow{\{C_{2\perp}\Theta\mathbin{\Vert} C_{23}^{''}\}}{(\frac{-n_{x}+\sqrt{3} n_{y}}{2},\frac{\sqrt{3} n_{x}+n_{y}}{2},n_{z})}{A}{-B}{(\frac{-\sqrt{3} P_{2}+P_{3}}{2},\frac{-P_{2}-\sqrt{3} P_{3}}{2},-P_{1})}{(\frac{\sqrt{3} M_{2}-M_{3}}{2},\frac{M_{2}+\sqrt{3} M_{3}}{2},M_{1})}
  \MOOJointRow{\{C_{2\perp}\Theta\mathbin{\Vert} C_{2y}\}}{(n_{x},-n_{y},n_{z})}{A}{-B}{(-P_{3},P_{2},-P_{1})}{(M_{3},-M_{2},M_{1})}
  \MOOJointRow{\{C_{2\perp}\Theta\mathbin{\Vert} C_{22}^{''}\}}{(\frac{-n_{x}-\sqrt{3} n_{y}}{2},\frac{-\sqrt{3} n_{x}+n_{y}}{2},n_{z})}{A}{-B}{(\frac{\sqrt{3} P_{2}+P_{3}}{2},\frac{-P_{2}+\sqrt{3} P_{3}}{2},-P_{1})}{(\frac{-\sqrt{3} M_{2}-M_{3}}{2},\frac{M_{2}-\sqrt{3} M_{3}}{2},M_{1})}
}
\MOOJointEndTable

\MOOJointTable{Wyckoff MOOs and tensorial forms for \mbox{\texttt{150.1.2.1.L}}, \mbox{\texttt{152.1.2.1.L}}, \mbox{\texttt{154.1.2.1.L}}}{tab:magnetic-orientation-090,tab:moo-responses-090}
\MOOJointClass{2}{a}{\(G_{a}=\bigl\{\)\(\{E\mathbin{\Vert} E\}\),\allowbreak{} \(\{E\mathbin{\Vert} C_{3}^{+}\}\),\allowbreak{} \(\{E\mathbin{\Vert} C_{3}^{-}\}\),\allowbreak{} \(\{C_{2\perp}\mathbin{\Vert} C_{23}^{''}\}\),\allowbreak{} \(\{C_{2\perp}\mathbin{\Vert} C_{2y}\}\),\allowbreak{} \(\{C_{2\perp}\mathbin{\Vert} C_{22}^{''}\}\)\(\bigr\}\)}{
  \MOOJointRow{\{E\mathbin{\Vert} E\}}{(0,0,1)}{A}{B}{(0,0,0)}{(0,0,0)}
  \MOOJointRow{\{\Theta\mathbin{\Vert} C_{23}^{''}\}}{(0,0,-1)}{A}{-B}{(0,0,0)}{(0,0,0)}
}
\MOOJointClass{6}{b}{\(G_{b}=\bigl\{\)\(\{E\mathbin{\Vert} E\}\),\allowbreak{} \(\{\Theta\mathbin{\Vert} C_{23}^{''}\}\)\(\bigr\}\)}{
  \MOOJointRow{\{E\mathbin{\Vert} E\}}{(\sqrt{3},-1,0)}{A}{0}{(-\sqrt{3} P_{1},P_{1},0)}{(\frac{M_{2}}{\sqrt{3}},M_{2},M_{1})}
  \MOOJointRow{\{E\mathbin{\Vert} C_{3}^{+}\}}{(0,2,0)}{A}{0}{(0,-2 P_{1},0)}{(\frac{-2 M_{2}}{\sqrt{3}},0,M_{1})}
  \MOOJointRow{\{E\mathbin{\Vert} C_{3}^{-}\}}{(-\sqrt{3},-1,0)}{A}{0}{(\sqrt{3} P_{1},P_{1},0)}{(\frac{M_{2}}{\sqrt{3}},-M_{2},M_{1})}
  \MOOJointRow{\{C_{2\perp}\Theta\mathbin{\Vert} E\}}{(-\sqrt{3},1,0)}{A}{0}{(-\sqrt{3} P_{1},P_{1},0)}{(-\frac{M_{2}}{\sqrt{3}},-M_{2},-M_{1})}
  \MOOJointRow{\{C_{2\perp}\Theta\mathbin{\Vert} C_{3}^{+}\}}{(0,-2,0)}{A}{0}{(0,-2 P_{1},0)}{(\frac{2 M_{2}}{\sqrt{3}},0,-M_{1})}
  \MOOJointRow{\{C_{2\perp}\Theta\mathbin{\Vert} C_{3}^{-}\}}{(\sqrt{3},1,0)}{A}{0}{(\sqrt{3} P_{1},P_{1},0)}{(-\frac{M_{2}}{\sqrt{3}},M_{2},-M_{1})}
}
\MOOJointClass{6}{c}{\(G_{c}=\bigl\{\)\(\{E\mathbin{\Vert} E\}\),\allowbreak{} \(\{C_{2\perp}\mathbin{\Vert} C_{23}^{''}\}\)\(\bigr\}\)}{
  \MOOJointRow{\{E\mathbin{\Vert} E\}}{(n_{x},\sqrt{3} n_{x},n_{z})}{A}{B}{(-\sqrt{3} P_{1},P_{1},0)}{(-\sqrt{3} M_{1},M_{1},0)}
  \MOOJointRow{\{E\mathbin{\Vert} C_{3}^{+}\}}{(-2 n_{x},0,n_{z})}{A}{B}{(0,-2 P_{1},0)}{(0,-2 M_{1},0)}
  \MOOJointRow{\{E\mathbin{\Vert} C_{3}^{-}\}}{(n_{x},-\sqrt{3} n_{x},n_{z})}{A}{B}{(\sqrt{3} P_{1},P_{1},0)}{(\sqrt{3} M_{1},M_{1},0)}
  \MOOJointRow{\{\Theta\mathbin{\Vert} C_{23}^{''}\}}{(-n_{x},-\sqrt{3} n_{x},-n_{z})}{A}{-B}{(-\sqrt{3} P_{1},P_{1},0)}{(\sqrt{3} M_{1},-M_{1},0)}
  \MOOJointRow{\{\Theta\mathbin{\Vert} C_{2y}\}}{(-n_{x},\sqrt{3} n_{x},-n_{z})}{A}{-B}{(\sqrt{3} P_{1},P_{1},0)}{(-\sqrt{3} M_{1},-M_{1},0)}
  \MOOJointRow{\{\Theta\mathbin{\Vert} C_{22}^{''}\}}{(2 n_{x},0,-n_{z})}{A}{-B}{(0,-2 P_{1},0)}{(0,2 M_{1},0)}
}
\MOOJointClass{12}{d}{\(G_{d}=\bigl\{\)\(\{E\mathbin{\Vert} E\}\)\(\bigr\}\)}{
  \MOOJointRow{\{E\mathbin{\Vert} E\}}{(n_{x},n_{y},n_{z})}{A}{B}{(P_{3},P_{2},P_{1})}{(M_{3},M_{2},M_{1})}
  \MOOJointRow{\{E\mathbin{\Vert} C_{3}^{+}\}}{(\frac{-n_{x}-\sqrt{3} n_{y}}{2},\frac{\sqrt{3} n_{x}-n_{y}}{2},n_{z})}{A}{B}{(\frac{-\sqrt{3} P_{2}-P_{3}}{2},\frac{-P_{2}+\sqrt{3} P_{3}}{2},P_{1})}{(\frac{-\sqrt{3} M_{2}-M_{3}}{2},\frac{-M_{2}+\sqrt{3} M_{3}}{2},M_{1})}
  \MOOJointRow{\{E\mathbin{\Vert} C_{3}^{-}\}}{(\frac{-n_{x}+\sqrt{3} n_{y}}{2},\frac{-\sqrt{3} n_{x}-n_{y}}{2},n_{z})}{A}{B}{(\frac{\sqrt{3} P_{2}-P_{3}}{2},\frac{-P_{2}-\sqrt{3} P_{3}}{2},P_{1})}{(\frac{\sqrt{3} M_{2}-M_{3}}{2},\frac{-M_{2}-\sqrt{3} M_{3}}{2},M_{1})}
  \MOOJointRow{\{\Theta\mathbin{\Vert} C_{23}^{''}\}}{(\frac{n_{x}-\sqrt{3} n_{y}}{2},\frac{-\sqrt{3} n_{x}-n_{y}}{2},-n_{z})}{A}{-B}{(\frac{-\sqrt{3} P_{2}+P_{3}}{2},\frac{-P_{2}-\sqrt{3} P_{3}}{2},-P_{1})}{(\frac{\sqrt{3} M_{2}-M_{3}}{2},\frac{M_{2}+\sqrt{3} M_{3}}{2},M_{1})}
  \MOOJointRow{\{\Theta\mathbin{\Vert} C_{2y}\}}{(-n_{x},n_{y},-n_{z})}{A}{-B}{(-P_{3},P_{2},-P_{1})}{(M_{3},-M_{2},M_{1})}
  \MOOJointRow{\{\Theta\mathbin{\Vert} C_{22}^{''}\}}{(\frac{n_{x}+\sqrt{3} n_{y}}{2},\frac{\sqrt{3} n_{x}-n_{y}}{2},-n_{z})}{A}{-B}{(\frac{\sqrt{3} P_{2}+P_{3}}{2},\frac{-P_{2}+\sqrt{3} P_{3}}{2},-P_{1})}{(\frac{-\sqrt{3} M_{2}-M_{3}}{2},\frac{M_{2}-\sqrt{3} M_{3}}{2},M_{1})}
  \MOOJointRow{\{C_{2\perp}\Theta\mathbin{\Vert} E\}}{(-n_{x},-n_{y},-n_{z})}{A}{-B}{(P_{3},P_{2},P_{1})}{(-M_{3},-M_{2},-M_{1})}
  \MOOJointRow{\{C_{2\perp}\Theta\mathbin{\Vert} C_{3}^{+}\}}{(\frac{n_{x}+\sqrt{3} n_{y}}{2},\frac{-\sqrt{3} n_{x}+n_{y}}{2},-n_{z})}{A}{-B}{(\frac{-\sqrt{3} P_{2}-P_{3}}{2},\frac{-P_{2}+\sqrt{3} P_{3}}{2},P_{1})}{(\frac{\sqrt{3} M_{2}+M_{3}}{2},\frac{M_{2}-\sqrt{3} M_{3}}{2},-M_{1})}
  \MOOJointRow{\{C_{2\perp}\Theta\mathbin{\Vert} C_{3}^{-}\}}{(\frac{n_{x}-\sqrt{3} n_{y}}{2},\frac{\sqrt{3} n_{x}+n_{y}}{2},-n_{z})}{A}{-B}{(\frac{\sqrt{3} P_{2}-P_{3}}{2},\frac{-P_{2}-\sqrt{3} P_{3}}{2},P_{1})}{(\frac{-\sqrt{3} M_{2}+M_{3}}{2},\frac{M_{2}+\sqrt{3} M_{3}}{2},-M_{1})}
  \MOOJointRow{\{C_{2\perp}\mathbin{\Vert} C_{23}^{''}\}}{(\frac{-n_{x}+\sqrt{3} n_{y}}{2},\frac{\sqrt{3} n_{x}+n_{y}}{2},n_{z})}{A}{B}{(\frac{-\sqrt{3} P_{2}+P_{3}}{2},\frac{-P_{2}-\sqrt{3} P_{3}}{2},-P_{1})}{(\frac{-\sqrt{3} M_{2}+M_{3}}{2},\frac{-M_{2}-\sqrt{3} M_{3}}{2},-M_{1})}
  \MOOJointRow{\{C_{2\perp}\mathbin{\Vert} C_{2y}\}}{(n_{x},-n_{y},n_{z})}{A}{B}{(-P_{3},P_{2},-P_{1})}{(-M_{3},M_{2},-M_{1})}
  \MOOJointRow{\{C_{2\perp}\mathbin{\Vert} C_{22}^{''}\}}{(\frac{-n_{x}-\sqrt{3} n_{y}}{2},\frac{-\sqrt{3} n_{x}+n_{y}}{2},n_{z})}{A}{B}{(\frac{\sqrt{3} P_{2}+P_{3}}{2},\frac{-P_{2}+\sqrt{3} P_{3}}{2},-P_{1})}{(\frac{\sqrt{3} M_{2}+M_{3}}{2},\frac{-M_{2}+\sqrt{3} M_{3}}{2},-M_{1})}
}
\MOOJointEndTable

\MOOJointTable{Wyckoff MOOs and tensorial forms for \mbox{\texttt{150.2.1.1.L}}, \mbox{\texttt{152.2.1.1.L}}, \mbox{\texttt{154.2.1.1.L}}}{tab:magnetic-orientation-091,tab:moo-responses-091}
\MOOJointClass{2}{a}{\(G_{a}=\bigl\{\)\(\{E\mathbin{\Vert} E\}\),\allowbreak{} \(\{E\mathbin{\Vert} C_{3}^{+}\}\),\allowbreak{} \(\{E\mathbin{\Vert} C_{3}^{-}\}\),\allowbreak{} \(\{\Theta\mathbin{\Vert} E\}\),\allowbreak{} \(\{\Theta\mathbin{\Vert} C_{3}^{+}\}\),\allowbreak{} \(\{\Theta\mathbin{\Vert} C_{3}^{-}\}\),\allowbreak{} \(\{C_{2\perp}\Theta\mathbin{\Vert} C_{23}^{''}\}\),\allowbreak{} \(\{C_{2\perp}\Theta\mathbin{\Vert} C_{2y}\}\),\allowbreak{} \(\{C_{2\perp}\Theta\mathbin{\Vert} C_{22}^{''}\}\),\allowbreak{} \(\{C_{2\perp}\mathbin{\Vert} C_{23}^{''}\}\),\allowbreak{} \(\{C_{2\perp}\mathbin{\Vert} C_{2y}\}\),\allowbreak{} \(\{C_{2\perp}\mathbin{\Vert} C_{22}^{''}\}\)\(\bigr\}\)}{
  \MOOJointRow{\{E\mathbin{\Vert} E\}}{(0,0,1)}{A}{0}{(0,0,0)}{(0,0,0)}
  \MOOJointRow{\{E\mathbin{\Vert} C_{23}^{''}\}}{(0,0,-1)}{A}{0}{(0,0,0)}{(0,0,0)}
}
\MOOJointClass{6}{b}{\(G_{b}=\bigl\{\)\(\{E\mathbin{\Vert} E\}\),\allowbreak{} \(\{E\mathbin{\Vert} C_{23}^{''}\}\),\allowbreak{} \(\{\Theta\mathbin{\Vert} E\}\),\allowbreak{} \(\{\Theta\mathbin{\Vert} C_{23}^{''}\}\)\(\bigr\}\)}{
  \MOOJointRow{\{E\mathbin{\Vert} E\}}{(\sqrt{3},-1,0)}{A}{0}{(-\sqrt{3} P_{1},P_{1},0)}{(0,0,0)}
  \MOOJointRow{\{E\mathbin{\Vert} C_{3}^{+}\}}{(0,2,0)}{A}{0}{(0,-2 P_{1},0)}{(0,0,0)}
  \MOOJointRow{\{E\mathbin{\Vert} C_{3}^{-}\}}{(-\sqrt{3},-1,0)}{A}{0}{(\sqrt{3} P_{1},P_{1},0)}{(0,0,0)}
  \MOOJointRow{\{C_{2\perp}\Theta\mathbin{\Vert} E\}}{(-\sqrt{3},1,0)}{A}{0}{(-\sqrt{3} P_{1},P_{1},0)}{(0,0,0)}
  \MOOJointRow{\{C_{2\perp}\Theta\mathbin{\Vert} C_{3}^{+}\}}{(0,-2,0)}{A}{0}{(0,-2 P_{1},0)}{(0,0,0)}
  \MOOJointRow{\{C_{2\perp}\Theta\mathbin{\Vert} C_{3}^{-}\}}{(\sqrt{3},1,0)}{A}{0}{(\sqrt{3} P_{1},P_{1},0)}{(0,0,0)}
}
\MOOJointClass{6}{c}{\(G_{c}=\bigl\{\)\(\{E\mathbin{\Vert} E\}\),\allowbreak{} \(\{\Theta\mathbin{\Vert} E\}\),\allowbreak{} \(\{C_{2\perp}\Theta\mathbin{\Vert} C_{23}^{''}\}\),\allowbreak{} \(\{C_{2\perp}\mathbin{\Vert} C_{23}^{''}\}\)\(\bigr\}\)}{
  \MOOJointRow{\{E\mathbin{\Vert} E\}}{(n_{x},\sqrt{3} n_{x},n_{z})}{A}{0}{(-\sqrt{3} P_{1},P_{1},0)}{(0,0,0)}
  \MOOJointRow{\{E\mathbin{\Vert} C_{3}^{+}\}}{(-2 n_{x},0,n_{z})}{A}{0}{(0,-2 P_{1},0)}{(0,0,0)}
  \MOOJointRow{\{E\mathbin{\Vert} C_{3}^{-}\}}{(n_{x},-\sqrt{3} n_{x},n_{z})}{A}{0}{(\sqrt{3} P_{1},P_{1},0)}{(0,0,0)}
  \MOOJointRow{\{E\mathbin{\Vert} C_{23}^{''}\}}{(-n_{x},-\sqrt{3} n_{x},-n_{z})}{A}{0}{(-\sqrt{3} P_{1},P_{1},0)}{(0,0,0)}
  \MOOJointRow{\{E\mathbin{\Vert} C_{2y}\}}{(-n_{x},\sqrt{3} n_{x},-n_{z})}{A}{0}{(\sqrt{3} P_{1},P_{1},0)}{(0,0,0)}
  \MOOJointRow{\{E\mathbin{\Vert} C_{22}^{''}\}}{(2 n_{x},0,-n_{z})}{A}{0}{(0,-2 P_{1},0)}{(0,0,0)}
}
\MOOJointClass{12}{d}{\(G_{d}=\bigl\{\)\(\{E\mathbin{\Vert} E\}\),\allowbreak{} \(\{\Theta\mathbin{\Vert} E\}\)\(\bigr\}\)}{
  \MOOJointRow{\{E\mathbin{\Vert} E\}}{(n_{x},n_{y},n_{z})}{A}{0}{(P_{3},P_{2},P_{1})}{(0,0,0)}
  \MOOJointRow{\{E\mathbin{\Vert} C_{3}^{+}\}}{(\frac{-n_{x}-\sqrt{3} n_{y}}{2},\frac{\sqrt{3} n_{x}-n_{y}}{2},n_{z})}{A}{0}{(\frac{-\sqrt{3} P_{2}-P_{3}}{2},\frac{-P_{2}+\sqrt{3} P_{3}}{2},P_{1})}{(0,0,0)}
  \MOOJointRow{\{E\mathbin{\Vert} C_{3}^{-}\}}{(\frac{-n_{x}+\sqrt{3} n_{y}}{2},\frac{-\sqrt{3} n_{x}-n_{y}}{2},n_{z})}{A}{0}{(\frac{\sqrt{3} P_{2}-P_{3}}{2},\frac{-P_{2}-\sqrt{3} P_{3}}{2},P_{1})}{(0,0,0)}
  \MOOJointRow{\{E\mathbin{\Vert} C_{23}^{''}\}}{(\frac{n_{x}-\sqrt{3} n_{y}}{2},\frac{-\sqrt{3} n_{x}-n_{y}}{2},-n_{z})}{A}{0}{(\frac{-\sqrt{3} P_{2}+P_{3}}{2},\frac{-P_{2}-\sqrt{3} P_{3}}{2},-P_{1})}{(0,0,0)}
  \MOOJointRow{\{E\mathbin{\Vert} C_{2y}\}}{(-n_{x},n_{y},-n_{z})}{A}{0}{(-P_{3},P_{2},-P_{1})}{(0,0,0)}
  \MOOJointRow{\{E\mathbin{\Vert} C_{22}^{''}\}}{(\frac{n_{x}+\sqrt{3} n_{y}}{2},\frac{\sqrt{3} n_{x}-n_{y}}{2},-n_{z})}{A}{0}{(\frac{\sqrt{3} P_{2}+P_{3}}{2},\frac{-P_{2}+\sqrt{3} P_{3}}{2},-P_{1})}{(0,0,0)}
  \MOOJointRow{\{C_{2\perp}\Theta\mathbin{\Vert} E\}}{(-n_{x},-n_{y},-n_{z})}{A}{0}{(P_{3},P_{2},P_{1})}{(0,0,0)}
  \MOOJointRow{\{C_{2\perp}\Theta\mathbin{\Vert} C_{3}^{+}\}}{(\frac{n_{x}+\sqrt{3} n_{y}}{2},\frac{-\sqrt{3} n_{x}+n_{y}}{2},-n_{z})}{A}{0}{(\frac{-\sqrt{3} P_{2}-P_{3}}{2},\frac{-P_{2}+\sqrt{3} P_{3}}{2},P_{1})}{(0,0,0)}
  \MOOJointRow{\{C_{2\perp}\Theta\mathbin{\Vert} C_{3}^{-}\}}{(\frac{n_{x}-\sqrt{3} n_{y}}{2},\frac{\sqrt{3} n_{x}+n_{y}}{2},-n_{z})}{A}{0}{(\frac{\sqrt{3} P_{2}-P_{3}}{2},\frac{-P_{2}-\sqrt{3} P_{3}}{2},P_{1})}{(0,0,0)}
  \MOOJointRow{\{C_{2\perp}\Theta\mathbin{\Vert} C_{23}^{''}\}}{(\frac{-n_{x}+\sqrt{3} n_{y}}{2},\frac{\sqrt{3} n_{x}+n_{y}}{2},n_{z})}{A}{0}{(\frac{-\sqrt{3} P_{2}+P_{3}}{2},\frac{-P_{2}-\sqrt{3} P_{3}}{2},-P_{1})}{(0,0,0)}
  \MOOJointRow{\{C_{2\perp}\Theta\mathbin{\Vert} C_{2y}\}}{(n_{x},-n_{y},n_{z})}{A}{0}{(-P_{3},P_{2},-P_{1})}{(0,0,0)}
  \MOOJointRow{\{C_{2\perp}\Theta\mathbin{\Vert} C_{22}^{''}\}}{(\frac{-n_{x}-\sqrt{3} n_{y}}{2},\frac{-\sqrt{3} n_{x}+n_{y}}{2},n_{z})}{A}{0}{(\frac{\sqrt{3} P_{2}+P_{3}}{2},\frac{-P_{2}+\sqrt{3} P_{3}}{2},-P_{1})}{(0,0,0)}
}
\MOOJointEndTable

\MOOJointTable{Wyckoff MOOs and tensorial forms for \mbox{\texttt{156.1.1.1.L}}, \mbox{\texttt{158.1.1.1.L}}}{tab:magnetic-orientation-095,tab:moo-responses-095}
\MOOJointClass{2}{a}{\(G_{a}=\bigl\{\)\(\{E\mathbin{\Vert} E\}\),\allowbreak{} \(\{E\mathbin{\Vert} C_{3}^{+}\}\),\allowbreak{} \(\{E\mathbin{\Vert} C_{3}^{-}\}\),\allowbreak{} \(\{C_{2\perp}\Theta\mathbin{\Vert} \sigma_{v3}\}\),\allowbreak{} \(\{C_{2\perp}\Theta\mathbin{\Vert} \sigma_{y}\}\),\allowbreak{} \(\{C_{2\perp}\Theta\mathbin{\Vert} \sigma_{v2}\}\)\(\bigr\}\)}{
  \MOOJointRow{\{E\mathbin{\Vert} E\}}{(0,0,1)}{0}{B}{(0,0,P_{1})}{(0,0,M_{1})}
  \MOOJointRow{\{E\mathbin{\Vert} \sigma_{v3}\}}{(0,0,-1)}{0}{-B}{(0,0,P_{1})}{(0,0,-M_{1})}
}
\MOOJointClass{6}{b}{\(G_{b}=\bigl\{\)\(\{E\mathbin{\Vert} E\}\),\allowbreak{} \(\{E\mathbin{\Vert} \sigma_{v3}\}\)\(\bigr\}\)}{
  \MOOJointRow{\{E\mathbin{\Vert} E\}}{(\sqrt{3},-1,0)}{0}{0}{(\frac{P_{2}}{\sqrt{3}},P_{2},P_{1})}{(-\sqrt{3} M_{1},M_{1},0)}
  \MOOJointRow{\{E\mathbin{\Vert} C_{3}^{+}\}}{(0,2,0)}{0}{0}{(\frac{-2 P_{2}}{\sqrt{3}},0,P_{1})}{(0,-2 M_{1},0)}
  \MOOJointRow{\{E\mathbin{\Vert} C_{3}^{-}\}}{(-\sqrt{3},-1,0)}{0}{0}{(\frac{P_{2}}{\sqrt{3}},-P_{2},P_{1})}{(\sqrt{3} M_{1},M_{1},0)}
  \MOOJointRow{\{C_{2\perp}\Theta\mathbin{\Vert} E\}}{(-\sqrt{3},1,0)}{0}{0}{(\frac{P_{2}}{\sqrt{3}},P_{2},P_{1})}{(\sqrt{3} M_{1},-M_{1},0)}
  \MOOJointRow{\{C_{2\perp}\Theta\mathbin{\Vert} C_{3}^{+}\}}{(0,-2,0)}{0}{0}{(\frac{-2 P_{2}}{\sqrt{3}},0,P_{1})}{(0,2 M_{1},0)}
  \MOOJointRow{\{C_{2\perp}\Theta\mathbin{\Vert} C_{3}^{-}\}}{(\sqrt{3},1,0)}{0}{0}{(\frac{P_{2}}{\sqrt{3}},-P_{2},P_{1})}{(-\sqrt{3} M_{1},-M_{1},0)}
}
\MOOJointClass{6}{c}{\(G_{c}=\bigl\{\)\(\{E\mathbin{\Vert} E\}\),\allowbreak{} \(\{C_{2\perp}\Theta\mathbin{\Vert} \sigma_{v3}\}\)\(\bigr\}\)}{
  \MOOJointRow{\{E\mathbin{\Vert} E\}}{(n_{x},\sqrt{3} n_{x},n_{z})}{0}{B}{(\frac{P_{2}}{\sqrt{3}},P_{2},P_{1})}{(\frac{M_{2}}{\sqrt{3}},M_{2},M_{1})}
  \MOOJointRow{\{E\mathbin{\Vert} C_{3}^{+}\}}{(-2 n_{x},0,n_{z})}{0}{B}{(\frac{-2 P_{2}}{\sqrt{3}},0,P_{1})}{(\frac{-2 M_{2}}{\sqrt{3}},0,M_{1})}
  \MOOJointRow{\{E\mathbin{\Vert} C_{3}^{-}\}}{(n_{x},-\sqrt{3} n_{x},n_{z})}{0}{B}{(\frac{P_{2}}{\sqrt{3}},-P_{2},P_{1})}{(\frac{M_{2}}{\sqrt{3}},-M_{2},M_{1})}
  \MOOJointRow{\{E\mathbin{\Vert} \sigma_{v3}\}}{(-n_{x},-\sqrt{3} n_{x},-n_{z})}{0}{-B}{(\frac{P_{2}}{\sqrt{3}},P_{2},P_{1})}{(-\frac{M_{2}}{\sqrt{3}},-M_{2},-M_{1})}
  \MOOJointRow{\{E\mathbin{\Vert} \sigma_{y}\}}{(-n_{x},\sqrt{3} n_{x},-n_{z})}{0}{-B}{(\frac{P_{2}}{\sqrt{3}},-P_{2},P_{1})}{(-\frac{M_{2}}{\sqrt{3}},M_{2},-M_{1})}
  \MOOJointRow{\{E\mathbin{\Vert} \sigma_{v2}\}}{(2 n_{x},0,-n_{z})}{0}{-B}{(\frac{-2 P_{2}}{\sqrt{3}},0,P_{1})}{(\frac{2 M_{2}}{\sqrt{3}},0,-M_{1})}
}
\MOOJointClass{12}{d}{\(G_{d}=\bigl\{\)\(\{E\mathbin{\Vert} E\}\)\(\bigr\}\)}{
  \MOOJointRow{\{E\mathbin{\Vert} E\}}{(n_{x},n_{y},n_{z})}{A}{B}{(P_{3},P_{2},P_{1})}{(M_{3},M_{2},M_{1})}
  \MOOJointRow{\{E\mathbin{\Vert} C_{3}^{+}\}}{(\frac{-n_{x}-\sqrt{3} n_{y}}{2},\frac{\sqrt{3} n_{x}-n_{y}}{2},n_{z})}{A}{B}{(\frac{-\sqrt{3} P_{2}-P_{3}}{2},\frac{-P_{2}+\sqrt{3} P_{3}}{2},P_{1})}{(\frac{-\sqrt{3} M_{2}-M_{3}}{2},\frac{-M_{2}+\sqrt{3} M_{3}}{2},M_{1})}
  \MOOJointRow{\{E\mathbin{\Vert} C_{3}^{-}\}}{(\frac{-n_{x}+\sqrt{3} n_{y}}{2},\frac{-\sqrt{3} n_{x}-n_{y}}{2},n_{z})}{A}{B}{(\frac{\sqrt{3} P_{2}-P_{3}}{2},\frac{-P_{2}-\sqrt{3} P_{3}}{2},P_{1})}{(\frac{\sqrt{3} M_{2}-M_{3}}{2},\frac{-M_{2}-\sqrt{3} M_{3}}{2},M_{1})}
  \MOOJointRow{\{E\mathbin{\Vert} \sigma_{v3}\}}{(\frac{n_{x}-\sqrt{3} n_{y}}{2},\frac{-\sqrt{3} n_{x}-n_{y}}{2},-n_{z})}{-A}{-B}{(\frac{\sqrt{3} P_{2}-P_{3}}{2},\frac{P_{2}+\sqrt{3} P_{3}}{2},P_{1})}{(\frac{-\sqrt{3} M_{2}+M_{3}}{2},\frac{-M_{2}-\sqrt{3} M_{3}}{2},-M_{1})}
  \MOOJointRow{\{E\mathbin{\Vert} \sigma_{y}\}}{(-n_{x},n_{y},-n_{z})}{-A}{-B}{(P_{3},-P_{2},P_{1})}{(-M_{3},M_{2},-M_{1})}
  \MOOJointRow{\{E\mathbin{\Vert} \sigma_{v2}\}}{(\frac{n_{x}+\sqrt{3} n_{y}}{2},\frac{\sqrt{3} n_{x}-n_{y}}{2},-n_{z})}{-A}{-B}{(\frac{-\sqrt{3} P_{2}-P_{3}}{2},\frac{P_{2}-\sqrt{3} P_{3}}{2},P_{1})}{(\frac{\sqrt{3} M_{2}+M_{3}}{2},\frac{-M_{2}+\sqrt{3} M_{3}}{2},-M_{1})}
  \MOOJointRow{\{C_{2\perp}\Theta\mathbin{\Vert} E\}}{(-n_{x},-n_{y},-n_{z})}{A}{-B}{(P_{3},P_{2},P_{1})}{(-M_{3},-M_{2},-M_{1})}
  \MOOJointRow{\{C_{2\perp}\Theta\mathbin{\Vert} C_{3}^{+}\}}{(\frac{n_{x}+\sqrt{3} n_{y}}{2},\frac{-\sqrt{3} n_{x}+n_{y}}{2},-n_{z})}{A}{-B}{(\frac{-\sqrt{3} P_{2}-P_{3}}{2},\frac{-P_{2}+\sqrt{3} P_{3}}{2},P_{1})}{(\frac{\sqrt{3} M_{2}+M_{3}}{2},\frac{M_{2}-\sqrt{3} M_{3}}{2},-M_{1})}
  \MOOJointRow{\{C_{2\perp}\Theta\mathbin{\Vert} C_{3}^{-}\}}{(\frac{n_{x}-\sqrt{3} n_{y}}{2},\frac{\sqrt{3} n_{x}+n_{y}}{2},-n_{z})}{A}{-B}{(\frac{\sqrt{3} P_{2}-P_{3}}{2},\frac{-P_{2}-\sqrt{3} P_{3}}{2},P_{1})}{(\frac{-\sqrt{3} M_{2}+M_{3}}{2},\frac{M_{2}+\sqrt{3} M_{3}}{2},-M_{1})}
  \MOOJointRow{\{C_{2\perp}\Theta\mathbin{\Vert} \sigma_{v3}\}}{(\frac{-n_{x}+\sqrt{3} n_{y}}{2},\frac{\sqrt{3} n_{x}+n_{y}}{2},n_{z})}{-A}{B}{(\frac{\sqrt{3} P_{2}-P_{3}}{2},\frac{P_{2}+\sqrt{3} P_{3}}{2},P_{1})}{(\frac{\sqrt{3} M_{2}-M_{3}}{2},\frac{M_{2}+\sqrt{3} M_{3}}{2},M_{1})}
  \MOOJointRow{\{C_{2\perp}\Theta\mathbin{\Vert} \sigma_{y}\}}{(n_{x},-n_{y},n_{z})}{-A}{B}{(P_{3},-P_{2},P_{1})}{(M_{3},-M_{2},M_{1})}
  \MOOJointRow{\{C_{2\perp}\Theta\mathbin{\Vert} \sigma_{v2}\}}{(\frac{-n_{x}-\sqrt{3} n_{y}}{2},\frac{-\sqrt{3} n_{x}+n_{y}}{2},n_{z})}{-A}{B}{(\frac{-\sqrt{3} P_{2}-P_{3}}{2},\frac{P_{2}-\sqrt{3} P_{3}}{2},P_{1})}{(\frac{-\sqrt{3} M_{2}-M_{3}}{2},\frac{M_{2}-\sqrt{3} M_{3}}{2},M_{1})}
}
\MOOJointEndTable

\MOOJointTable{Wyckoff MOOs and tensorial forms for \mbox{\texttt{156.1.2.1.L}}, \mbox{\texttt{158.1.2.1.L}}}{tab:magnetic-orientation-096,tab:moo-responses-096}
\MOOJointClass{2}{a}{\(G_{a}=\bigl\{\)\(\{E\mathbin{\Vert} E\}\),\allowbreak{} \(\{E\mathbin{\Vert} C_{3}^{+}\}\),\allowbreak{} \(\{E\mathbin{\Vert} C_{3}^{-}\}\),\allowbreak{} \(\{C_{2\perp}\mathbin{\Vert} \sigma_{v3}\}\),\allowbreak{} \(\{C_{2\perp}\mathbin{\Vert} \sigma_{y}\}\),\allowbreak{} \(\{C_{2\perp}\mathbin{\Vert} \sigma_{v2}\}\)\(\bigr\}\)}{
  \MOOJointRow{\{E\mathbin{\Vert} E\}}{(0,0,1)}{0}{0}{(0,0,P_{1})}{(0,0,0)}
  \MOOJointRow{\{\Theta\mathbin{\Vert} \sigma_{v3}\}}{(0,0,-1)}{0}{0}{(0,0,P_{1})}{(0,0,0)}
}
\MOOJointClass{6}{b}{\(G_{b}=\bigl\{\)\(\{E\mathbin{\Vert} E\}\),\allowbreak{} \(\{\Theta\mathbin{\Vert} \sigma_{v3}\}\)\(\bigr\}\)}{
  \MOOJointRow{\{E\mathbin{\Vert} E\}}{(\sqrt{3},-1,0)}{0}{B}{(\frac{P_{2}}{\sqrt{3}},P_{2},P_{1})}{(\frac{M_{2}}{\sqrt{3}},M_{2},M_{1})}
  \MOOJointRow{\{E\mathbin{\Vert} C_{3}^{+}\}}{(0,2,0)}{0}{B}{(\frac{-2 P_{2}}{\sqrt{3}},0,P_{1})}{(\frac{-2 M_{2}}{\sqrt{3}},0,M_{1})}
  \MOOJointRow{\{E\mathbin{\Vert} C_{3}^{-}\}}{(-\sqrt{3},-1,0)}{0}{B}{(\frac{P_{2}}{\sqrt{3}},-P_{2},P_{1})}{(\frac{M_{2}}{\sqrt{3}},-M_{2},M_{1})}
  \MOOJointRow{\{C_{2\perp}\Theta\mathbin{\Vert} E\}}{(-\sqrt{3},1,0)}{0}{-B}{(\frac{P_{2}}{\sqrt{3}},P_{2},P_{1})}{(-\frac{M_{2}}{\sqrt{3}},-M_{2},-M_{1})}
  \MOOJointRow{\{C_{2\perp}\Theta\mathbin{\Vert} C_{3}^{+}\}}{(0,-2,0)}{0}{-B}{(\frac{-2 P_{2}}{\sqrt{3}},0,P_{1})}{(\frac{2 M_{2}}{\sqrt{3}},0,-M_{1})}
  \MOOJointRow{\{C_{2\perp}\Theta\mathbin{\Vert} C_{3}^{-}\}}{(\sqrt{3},1,0)}{0}{-B}{(\frac{P_{2}}{\sqrt{3}},-P_{2},P_{1})}{(-\frac{M_{2}}{\sqrt{3}},M_{2},-M_{1})}
}
\MOOJointClass{6}{c}{\(G_{c}=\bigl\{\)\(\{E\mathbin{\Vert} E\}\),\allowbreak{} \(\{C_{2\perp}\mathbin{\Vert} \sigma_{v3}\}\)\(\bigr\}\)}{
  \MOOJointRow{\{E\mathbin{\Vert} E\}}{(n_{x},\sqrt{3} n_{x},n_{z})}{0}{0}{(\frac{P_{2}}{\sqrt{3}},P_{2},P_{1})}{(-\sqrt{3} M_{1},M_{1},0)}
  \MOOJointRow{\{E\mathbin{\Vert} C_{3}^{+}\}}{(-2 n_{x},0,n_{z})}{0}{0}{(\frac{-2 P_{2}}{\sqrt{3}},0,P_{1})}{(0,-2 M_{1},0)}
  \MOOJointRow{\{E\mathbin{\Vert} C_{3}^{-}\}}{(n_{x},-\sqrt{3} n_{x},n_{z})}{0}{0}{(\frac{P_{2}}{\sqrt{3}},-P_{2},P_{1})}{(\sqrt{3} M_{1},M_{1},0)}
  \MOOJointRow{\{\Theta\mathbin{\Vert} \sigma_{v3}\}}{(-n_{x},-\sqrt{3} n_{x},-n_{z})}{0}{0}{(\frac{P_{2}}{\sqrt{3}},P_{2},P_{1})}{(\sqrt{3} M_{1},-M_{1},0)}
  \MOOJointRow{\{\Theta\mathbin{\Vert} \sigma_{y}\}}{(-n_{x},\sqrt{3} n_{x},-n_{z})}{0}{0}{(\frac{P_{2}}{\sqrt{3}},-P_{2},P_{1})}{(-\sqrt{3} M_{1},-M_{1},0)}
  \MOOJointRow{\{\Theta\mathbin{\Vert} \sigma_{v2}\}}{(2 n_{x},0,-n_{z})}{0}{0}{(\frac{-2 P_{2}}{\sqrt{3}},0,P_{1})}{(0,2 M_{1},0)}
}
\MOOJointClass{12}{d}{\(G_{d}=\bigl\{\)\(\{E\mathbin{\Vert} E\}\)\(\bigr\}\)}{
  \MOOJointRow{\{E\mathbin{\Vert} E\}}{(n_{x},n_{y},n_{z})}{A}{B}{(P_{3},P_{2},P_{1})}{(M_{3},M_{2},M_{1})}
  \MOOJointRow{\{E\mathbin{\Vert} C_{3}^{+}\}}{(\frac{-n_{x}-\sqrt{3} n_{y}}{2},\frac{\sqrt{3} n_{x}-n_{y}}{2},n_{z})}{A}{B}{(\frac{-\sqrt{3} P_{2}-P_{3}}{2},\frac{-P_{2}+\sqrt{3} P_{3}}{2},P_{1})}{(\frac{-\sqrt{3} M_{2}-M_{3}}{2},\frac{-M_{2}+\sqrt{3} M_{3}}{2},M_{1})}
  \MOOJointRow{\{E\mathbin{\Vert} C_{3}^{-}\}}{(\frac{-n_{x}+\sqrt{3} n_{y}}{2},\frac{-\sqrt{3} n_{x}-n_{y}}{2},n_{z})}{A}{B}{(\frac{\sqrt{3} P_{2}-P_{3}}{2},\frac{-P_{2}-\sqrt{3} P_{3}}{2},P_{1})}{(\frac{\sqrt{3} M_{2}-M_{3}}{2},\frac{-M_{2}-\sqrt{3} M_{3}}{2},M_{1})}
  \MOOJointRow{\{\Theta\mathbin{\Vert} \sigma_{v3}\}}{(\frac{n_{x}-\sqrt{3} n_{y}}{2},\frac{-\sqrt{3} n_{x}-n_{y}}{2},-n_{z})}{-A}{B}{(\frac{\sqrt{3} P_{2}-P_{3}}{2},\frac{P_{2}+\sqrt{3} P_{3}}{2},P_{1})}{(\frac{\sqrt{3} M_{2}-M_{3}}{2},\frac{M_{2}+\sqrt{3} M_{3}}{2},M_{1})}
  \MOOJointRow{\{\Theta\mathbin{\Vert} \sigma_{y}\}}{(-n_{x},n_{y},-n_{z})}{-A}{B}{(P_{3},-P_{2},P_{1})}{(M_{3},-M_{2},M_{1})}
  \MOOJointRow{\{\Theta\mathbin{\Vert} \sigma_{v2}\}}{(\frac{n_{x}+\sqrt{3} n_{y}}{2},\frac{\sqrt{3} n_{x}-n_{y}}{2},-n_{z})}{-A}{B}{(\frac{-\sqrt{3} P_{2}-P_{3}}{2},\frac{P_{2}-\sqrt{3} P_{3}}{2},P_{1})}{(\frac{-\sqrt{3} M_{2}-M_{3}}{2},\frac{M_{2}-\sqrt{3} M_{3}}{2},M_{1})}
  \MOOJointRow{\{C_{2\perp}\Theta\mathbin{\Vert} E\}}{(-n_{x},-n_{y},-n_{z})}{A}{-B}{(P_{3},P_{2},P_{1})}{(-M_{3},-M_{2},-M_{1})}
  \MOOJointRow{\{C_{2\perp}\Theta\mathbin{\Vert} C_{3}^{+}\}}{(\frac{n_{x}+\sqrt{3} n_{y}}{2},\frac{-\sqrt{3} n_{x}+n_{y}}{2},-n_{z})}{A}{-B}{(\frac{-\sqrt{3} P_{2}-P_{3}}{2},\frac{-P_{2}+\sqrt{3} P_{3}}{2},P_{1})}{(\frac{\sqrt{3} M_{2}+M_{3}}{2},\frac{M_{2}-\sqrt{3} M_{3}}{2},-M_{1})}
  \MOOJointRow{\{C_{2\perp}\Theta\mathbin{\Vert} C_{3}^{-}\}}{(\frac{n_{x}-\sqrt{3} n_{y}}{2},\frac{\sqrt{3} n_{x}+n_{y}}{2},-n_{z})}{A}{-B}{(\frac{\sqrt{3} P_{2}-P_{3}}{2},\frac{-P_{2}-\sqrt{3} P_{3}}{2},P_{1})}{(\frac{-\sqrt{3} M_{2}+M_{3}}{2},\frac{M_{2}+\sqrt{3} M_{3}}{2},-M_{1})}
  \MOOJointRow{\{C_{2\perp}\mathbin{\Vert} \sigma_{v3}\}}{(\frac{-n_{x}+\sqrt{3} n_{y}}{2},\frac{\sqrt{3} n_{x}+n_{y}}{2},n_{z})}{-A}{-B}{(\frac{\sqrt{3} P_{2}-P_{3}}{2},\frac{P_{2}+\sqrt{3} P_{3}}{2},P_{1})}{(\frac{-\sqrt{3} M_{2}+M_{3}}{2},\frac{-M_{2}-\sqrt{3} M_{3}}{2},-M_{1})}
  \MOOJointRow{\{C_{2\perp}\mathbin{\Vert} \sigma_{y}\}}{(n_{x},-n_{y},n_{z})}{-A}{-B}{(P_{3},-P_{2},P_{1})}{(-M_{3},M_{2},-M_{1})}
  \MOOJointRow{\{C_{2\perp}\mathbin{\Vert} \sigma_{v2}\}}{(\frac{-n_{x}-\sqrt{3} n_{y}}{2},\frac{-\sqrt{3} n_{x}+n_{y}}{2},n_{z})}{-A}{-B}{(\frac{-\sqrt{3} P_{2}-P_{3}}{2},\frac{P_{2}-\sqrt{3} P_{3}}{2},P_{1})}{(\frac{\sqrt{3} M_{2}+M_{3}}{2},\frac{-M_{2}+\sqrt{3} M_{3}}{2},-M_{1})}
}
\MOOJointEndTable

\MOOJointTable{Wyckoff MOOs and tensorial forms for \mbox{\texttt{156.2.1.1.L}}, \mbox{\texttt{156.2.1.2.L}}}{tab:magnetic-orientation-097,tab:moo-responses-097}
\MOOJointClass{2}{a}{\(G_{a}=\bigl\{\)\(\{E\mathbin{\Vert} E\}\),\allowbreak{} \(\{E\mathbin{\Vert} C_{3}^{+}\}\),\allowbreak{} \(\{E\mathbin{\Vert} C_{3}^{-}\}\),\allowbreak{} \(\{\Theta\mathbin{\Vert} E\}\),\allowbreak{} \(\{\Theta\mathbin{\Vert} C_{3}^{+}\}\),\allowbreak{} \(\{\Theta\mathbin{\Vert} C_{3}^{-}\}\),\allowbreak{} \(\{C_{2\perp}\Theta\mathbin{\Vert} \sigma_{v3}\}\),\allowbreak{} \(\{C_{2\perp}\Theta\mathbin{\Vert} \sigma_{y}\}\),\allowbreak{} \(\{C_{2\perp}\Theta\mathbin{\Vert} \sigma_{v2}\}\),\allowbreak{} \(\{C_{2\perp}\mathbin{\Vert} \sigma_{v3}\}\),\allowbreak{} \(\{C_{2\perp}\mathbin{\Vert} \sigma_{y}\}\),\allowbreak{} \(\{C_{2\perp}\mathbin{\Vert} \sigma_{v2}\}\)\(\bigr\}\)}{
  \MOOJointRow{\{E\mathbin{\Vert} E\}}{(0,0,1)}{0}{0}{(0,0,P_{1})}{(0,0,0)}
  \MOOJointRow{\{E\mathbin{\Vert} \sigma_{v3}\}}{(0,0,-1)}{0}{0}{(0,0,P_{1})}{(0,0,0)}
}
\MOOJointClass{6}{b}{\(G_{b}=\bigl\{\)\(\{E\mathbin{\Vert} E\}\),\allowbreak{} \(\{E\mathbin{\Vert} \sigma_{v3}\}\),\allowbreak{} \(\{\Theta\mathbin{\Vert} E\}\),\allowbreak{} \(\{\Theta\mathbin{\Vert} \sigma_{v3}\}\)\(\bigr\}\)}{
  \MOOJointRow{\{E\mathbin{\Vert} E\}}{(\sqrt{3},-1,0)}{0}{0}{(\frac{P_{2}}{\sqrt{3}},P_{2},P_{1})}{(0,0,0)}
  \MOOJointRow{\{E\mathbin{\Vert} C_{3}^{+}\}}{(0,2,0)}{0}{0}{(\frac{-2 P_{2}}{\sqrt{3}},0,P_{1})}{(0,0,0)}
  \MOOJointRow{\{E\mathbin{\Vert} C_{3}^{-}\}}{(-\sqrt{3},-1,0)}{0}{0}{(\frac{P_{2}}{\sqrt{3}},-P_{2},P_{1})}{(0,0,0)}
  \MOOJointRow{\{C_{2\perp}\Theta\mathbin{\Vert} E\}}{(-\sqrt{3},1,0)}{0}{0}{(\frac{P_{2}}{\sqrt{3}},P_{2},P_{1})}{(0,0,0)}
  \MOOJointRow{\{C_{2\perp}\Theta\mathbin{\Vert} C_{3}^{+}\}}{(0,-2,0)}{0}{0}{(\frac{-2 P_{2}}{\sqrt{3}},0,P_{1})}{(0,0,0)}
  \MOOJointRow{\{C_{2\perp}\Theta\mathbin{\Vert} C_{3}^{-}\}}{(\sqrt{3},1,0)}{0}{0}{(\frac{P_{2}}{\sqrt{3}},-P_{2},P_{1})}{(0,0,0)}
}
\MOOJointClass{6}{c}{\(G_{c}=\bigl\{\)\(\{E\mathbin{\Vert} E\}\),\allowbreak{} \(\{\Theta\mathbin{\Vert} E\}\),\allowbreak{} \(\{C_{2\perp}\Theta\mathbin{\Vert} \sigma_{v3}\}\),\allowbreak{} \(\{C_{2\perp}\mathbin{\Vert} \sigma_{v3}\}\)\(\bigr\}\)}{
  \MOOJointRow{\{E\mathbin{\Vert} E\}}{(n_{x},\sqrt{3} n_{x},n_{z})}{0}{0}{(\frac{P_{2}}{\sqrt{3}},P_{2},P_{1})}{(0,0,0)}
  \MOOJointRow{\{E\mathbin{\Vert} C_{3}^{+}\}}{(-2 n_{x},0,n_{z})}{0}{0}{(\frac{-2 P_{2}}{\sqrt{3}},0,P_{1})}{(0,0,0)}
  \MOOJointRow{\{E\mathbin{\Vert} C_{3}^{-}\}}{(n_{x},-\sqrt{3} n_{x},n_{z})}{0}{0}{(\frac{P_{2}}{\sqrt{3}},-P_{2},P_{1})}{(0,0,0)}
  \MOOJointRow{\{E\mathbin{\Vert} \sigma_{v3}\}}{(-n_{x},-\sqrt{3} n_{x},-n_{z})}{0}{0}{(\frac{P_{2}}{\sqrt{3}},P_{2},P_{1})}{(0,0,0)}
  \MOOJointRow{\{E\mathbin{\Vert} \sigma_{y}\}}{(-n_{x},\sqrt{3} n_{x},-n_{z})}{0}{0}{(\frac{P_{2}}{\sqrt{3}},-P_{2},P_{1})}{(0,0,0)}
  \MOOJointRow{\{E\mathbin{\Vert} \sigma_{v2}\}}{(2 n_{x},0,-n_{z})}{0}{0}{(\frac{-2 P_{2}}{\sqrt{3}},0,P_{1})}{(0,0,0)}
}
\MOOJointClass{12}{d}{\(G_{d}=\bigl\{\)\(\{E\mathbin{\Vert} E\}\),\allowbreak{} \(\{\Theta\mathbin{\Vert} E\}\)\(\bigr\}\)}{
  \MOOJointRow{\{E\mathbin{\Vert} E\}}{(n_{x},n_{y},n_{z})}{A}{0}{(P_{3},P_{2},P_{1})}{(0,0,0)}
  \MOOJointRow{\{E\mathbin{\Vert} C_{3}^{+}\}}{(\frac{-n_{x}-\sqrt{3} n_{y}}{2},\frac{\sqrt{3} n_{x}-n_{y}}{2},n_{z})}{A}{0}{(\frac{-\sqrt{3} P_{2}-P_{3}}{2},\frac{-P_{2}+\sqrt{3} P_{3}}{2},P_{1})}{(0,0,0)}
  \MOOJointRow{\{E\mathbin{\Vert} C_{3}^{-}\}}{(\frac{-n_{x}+\sqrt{3} n_{y}}{2},\frac{-\sqrt{3} n_{x}-n_{y}}{2},n_{z})}{A}{0}{(\frac{\sqrt{3} P_{2}-P_{3}}{2},\frac{-P_{2}-\sqrt{3} P_{3}}{2},P_{1})}{(0,0,0)}
  \MOOJointRow{\{E\mathbin{\Vert} \sigma_{v3}\}}{(\frac{n_{x}-\sqrt{3} n_{y}}{2},\frac{-\sqrt{3} n_{x}-n_{y}}{2},-n_{z})}{-A}{0}{(\frac{\sqrt{3} P_{2}-P_{3}}{2},\frac{P_{2}+\sqrt{3} P_{3}}{2},P_{1})}{(0,0,0)}
  \MOOJointRow{\{E\mathbin{\Vert} \sigma_{y}\}}{(-n_{x},n_{y},-n_{z})}{-A}{0}{(P_{3},-P_{2},P_{1})}{(0,0,0)}
  \MOOJointRow{\{E\mathbin{\Vert} \sigma_{v2}\}}{(\frac{n_{x}+\sqrt{3} n_{y}}{2},\frac{\sqrt{3} n_{x}-n_{y}}{2},-n_{z})}{-A}{0}{(\frac{-\sqrt{3} P_{2}-P_{3}}{2},\frac{P_{2}-\sqrt{3} P_{3}}{2},P_{1})}{(0,0,0)}
  \MOOJointRow{\{C_{2\perp}\Theta\mathbin{\Vert} E\}}{(-n_{x},-n_{y},-n_{z})}{A}{0}{(P_{3},P_{2},P_{1})}{(0,0,0)}
  \MOOJointRow{\{C_{2\perp}\Theta\mathbin{\Vert} C_{3}^{+}\}}{(\frac{n_{x}+\sqrt{3} n_{y}}{2},\frac{-\sqrt{3} n_{x}+n_{y}}{2},-n_{z})}{A}{0}{(\frac{-\sqrt{3} P_{2}-P_{3}}{2},\frac{-P_{2}+\sqrt{3} P_{3}}{2},P_{1})}{(0,0,0)}
  \MOOJointRow{\{C_{2\perp}\Theta\mathbin{\Vert} C_{3}^{-}\}}{(\frac{n_{x}-\sqrt{3} n_{y}}{2},\frac{\sqrt{3} n_{x}+n_{y}}{2},-n_{z})}{A}{0}{(\frac{\sqrt{3} P_{2}-P_{3}}{2},\frac{-P_{2}-\sqrt{3} P_{3}}{2},P_{1})}{(0,0,0)}
  \MOOJointRow{\{C_{2\perp}\Theta\mathbin{\Vert} \sigma_{v3}\}}{(\frac{-n_{x}+\sqrt{3} n_{y}}{2},\frac{\sqrt{3} n_{x}+n_{y}}{2},n_{z})}{-A}{0}{(\frac{\sqrt{3} P_{2}-P_{3}}{2},\frac{P_{2}+\sqrt{3} P_{3}}{2},P_{1})}{(0,0,0)}
  \MOOJointRow{\{C_{2\perp}\Theta\mathbin{\Vert} \sigma_{y}\}}{(n_{x},-n_{y},n_{z})}{-A}{0}{(P_{3},-P_{2},P_{1})}{(0,0,0)}
  \MOOJointRow{\{C_{2\perp}\Theta\mathbin{\Vert} \sigma_{v2}\}}{(\frac{-n_{x}-\sqrt{3} n_{y}}{2},\frac{-\sqrt{3} n_{x}+n_{y}}{2},n_{z})}{-A}{0}{(\frac{-\sqrt{3} P_{2}-P_{3}}{2},\frac{P_{2}-\sqrt{3} P_{3}}{2},P_{1})}{(0,0,0)}
}
\MOOJointEndTable

\MOOJointTable{Wyckoff MOOs and tensorial forms for \mbox{\texttt{157.1.1.1.L}}, \mbox{\texttt{159.1.1.1.L}}, \mbox{\texttt{160.1.1.1.L}}, \mbox{\texttt{161.1.1.1.L}}}{tab:magnetic-orientation-098,tab:magnetic-orientation-101,tab:moo-responses-098,tab:moo-responses-101}
\MOOJointClass{2}{a}{\(G_{a}=\bigl\{\)\(\{E\mathbin{\Vert} E\}\),\allowbreak{} \(\{E\mathbin{\Vert} C_{3}^{+}\}\),\allowbreak{} \(\{E\mathbin{\Vert} C_{3}^{-}\}\),\allowbreak{} \(\{C_{2\perp}\Theta\mathbin{\Vert} \sigma_{d3}\}\),\allowbreak{} \(\{C_{2\perp}\Theta\mathbin{\Vert} \sigma_{x}\}\),\allowbreak{} \(\{C_{2\perp}\Theta\mathbin{\Vert} \sigma_{d2}\}\)\(\bigr\}\)}{
  \MOOJointRow{\{E\mathbin{\Vert} E\}}{(0,0,1)}{0}{B}{(0,0,P_{1})}{(0,0,M_{1})}
  \MOOJointRow{\{E\mathbin{\Vert} \sigma_{d3}\}}{(0,0,-1)}{0}{-B}{(0,0,P_{1})}{(0,0,-M_{1})}
}
\MOOJointClass{6}{b}{\(G_{b}=\bigl\{\)\(\{E\mathbin{\Vert} E\}\),\allowbreak{} \(\{E\mathbin{\Vert} \sigma_{d3}\}\)\(\bigr\}\)}{
  \MOOJointRow{\{E\mathbin{\Vert} E\}}{(1,\sqrt{3},0)}{0}{0}{(-\sqrt{3} P_{2},P_{2},P_{1})}{(\frac{M_{1}}{\sqrt{3}},M_{1},0)}
  \MOOJointRow{\{E\mathbin{\Vert} C_{3}^{+}\}}{(-2,0,0)}{0}{0}{(0,-2 P_{2},P_{1})}{(\frac{-2 M_{1}}{\sqrt{3}},0,0)}
  \MOOJointRow{\{E\mathbin{\Vert} C_{3}^{-}\}}{(1,-\sqrt{3},0)}{0}{0}{(\sqrt{3} P_{2},P_{2},P_{1})}{(\frac{M_{1}}{\sqrt{3}},-M_{1},0)}
  \MOOJointRow{\{C_{2\perp}\Theta\mathbin{\Vert} E\}}{(-1,-\sqrt{3},0)}{0}{0}{(-\sqrt{3} P_{2},P_{2},P_{1})}{(-\frac{M_{1}}{\sqrt{3}},-M_{1},0)}
  \MOOJointRow{\{C_{2\perp}\Theta\mathbin{\Vert} C_{3}^{+}\}}{(2,0,0)}{0}{0}{(0,-2 P_{2},P_{1})}{(\frac{2 M_{1}}{\sqrt{3}},0,0)}
  \MOOJointRow{\{C_{2\perp}\Theta\mathbin{\Vert} C_{3}^{-}\}}{(-1,\sqrt{3},0)}{0}{0}{(\sqrt{3} P_{2},P_{2},P_{1})}{(-\frac{M_{1}}{\sqrt{3}},M_{1},0)}
}
\MOOJointClass{6}{c}{\(G_{c}=\bigl\{\)\(\{E\mathbin{\Vert} E\}\),\allowbreak{} \(\{C_{2\perp}\Theta\mathbin{\Vert} \sigma_{d3}\}\)\(\bigr\}\)}{
  \MOOJointRow{\{E\mathbin{\Vert} E\}}{(\sqrt{3} n_{x},-n_{x},n_{z})}{0}{B}{(-\sqrt{3} P_{2},P_{2},P_{1})}{(-\sqrt{3} M_{2},M_{2},M_{1})}
  \MOOJointRow{\{E\mathbin{\Vert} C_{3}^{+}\}}{(0,2 n_{x},n_{z})}{0}{B}{(0,-2 P_{2},P_{1})}{(0,-2 M_{2},M_{1})}
  \MOOJointRow{\{E\mathbin{\Vert} C_{3}^{-}\}}{(-\sqrt{3} n_{x},-n_{x},n_{z})}{0}{B}{(\sqrt{3} P_{2},P_{2},P_{1})}{(\sqrt{3} M_{2},M_{2},M_{1})}
  \MOOJointRow{\{E\mathbin{\Vert} \sigma_{d3}\}}{(-\sqrt{3} n_{x},n_{x},-n_{z})}{0}{-B}{(-\sqrt{3} P_{2},P_{2},P_{1})}{(\sqrt{3} M_{2},-M_{2},-M_{1})}
  \MOOJointRow{\{E\mathbin{\Vert} \sigma_{x}\}}{(\sqrt{3} n_{x},n_{x},-n_{z})}{0}{-B}{(\sqrt{3} P_{2},P_{2},P_{1})}{(-\sqrt{3} M_{2},-M_{2},-M_{1})}
  \MOOJointRow{\{E\mathbin{\Vert} \sigma_{d2}\}}{(0,-2 n_{x},-n_{z})}{0}{-B}{(0,-2 P_{2},P_{1})}{(0,2 M_{2},-M_{1})}
}
\MOOJointClass{12}{d}{\(G_{d}=\bigl\{\)\(\{E\mathbin{\Vert} E\}\)\(\bigr\}\)}{
  \MOOJointRow{\{E\mathbin{\Vert} E\}}{(n_{x},n_{y},n_{z})}{A}{B}{(P_{3},P_{2},P_{1})}{(M_{3},M_{2},M_{1})}
  \MOOJointRow{\{E\mathbin{\Vert} C_{3}^{+}\}}{(\frac{-n_{x}-\sqrt{3} n_{y}}{2},\frac{\sqrt{3} n_{x}-n_{y}}{2},n_{z})}{A}{B}{(\frac{-\sqrt{3} P_{2}-P_{3}}{2},\frac{-P_{2}+\sqrt{3} P_{3}}{2},P_{1})}{(\frac{-\sqrt{3} M_{2}-M_{3}}{2},\frac{-M_{2}+\sqrt{3} M_{3}}{2},M_{1})}
  \MOOJointRow{\{E\mathbin{\Vert} C_{3}^{-}\}}{(\frac{-n_{x}+\sqrt{3} n_{y}}{2},\frac{-\sqrt{3} n_{x}-n_{y}}{2},n_{z})}{A}{B}{(\frac{\sqrt{3} P_{2}-P_{3}}{2},\frac{-P_{2}-\sqrt{3} P_{3}}{2},P_{1})}{(\frac{\sqrt{3} M_{2}-M_{3}}{2},\frac{-M_{2}-\sqrt{3} M_{3}}{2},M_{1})}
  \MOOJointRow{\{E\mathbin{\Vert} \sigma_{d3}\}}{(\frac{-n_{x}+\sqrt{3} n_{y}}{2},\frac{\sqrt{3} n_{x}+n_{y}}{2},-n_{z})}{-A}{-B}{(\frac{-\sqrt{3} P_{2}+P_{3}}{2},\frac{-P_{2}-\sqrt{3} P_{3}}{2},P_{1})}{(\frac{\sqrt{3} M_{2}-M_{3}}{2},\frac{M_{2}+\sqrt{3} M_{3}}{2},-M_{1})}
  \MOOJointRow{\{E\mathbin{\Vert} \sigma_{x}\}}{(n_{x},-n_{y},-n_{z})}{-A}{-B}{(-P_{3},P_{2},P_{1})}{(M_{3},-M_{2},-M_{1})}
  \MOOJointRow{\{E\mathbin{\Vert} \sigma_{d2}\}}{(\frac{-n_{x}-\sqrt{3} n_{y}}{2},\frac{-\sqrt{3} n_{x}+n_{y}}{2},-n_{z})}{-A}{-B}{(\frac{\sqrt{3} P_{2}+P_{3}}{2},\frac{-P_{2}+\sqrt{3} P_{3}}{2},P_{1})}{(\frac{-\sqrt{3} M_{2}-M_{3}}{2},\frac{M_{2}-\sqrt{3} M_{3}}{2},-M_{1})}
  \MOOJointRow{\{C_{2\perp}\Theta\mathbin{\Vert} E\}}{(-n_{x},-n_{y},-n_{z})}{A}{-B}{(P_{3},P_{2},P_{1})}{(-M_{3},-M_{2},-M_{1})}
  \MOOJointRow{\{C_{2\perp}\Theta\mathbin{\Vert} C_{3}^{+}\}}{(\frac{n_{x}+\sqrt{3} n_{y}}{2},\frac{-\sqrt{3} n_{x}+n_{y}}{2},-n_{z})}{A}{-B}{(\frac{-\sqrt{3} P_{2}-P_{3}}{2},\frac{-P_{2}+\sqrt{3} P_{3}}{2},P_{1})}{(\frac{\sqrt{3} M_{2}+M_{3}}{2},\frac{M_{2}-\sqrt{3} M_{3}}{2},-M_{1})}
  \MOOJointRow{\{C_{2\perp}\Theta\mathbin{\Vert} C_{3}^{-}\}}{(\frac{n_{x}-\sqrt{3} n_{y}}{2},\frac{\sqrt{3} n_{x}+n_{y}}{2},-n_{z})}{A}{-B}{(\frac{\sqrt{3} P_{2}-P_{3}}{2},\frac{-P_{2}-\sqrt{3} P_{3}}{2},P_{1})}{(\frac{-\sqrt{3} M_{2}+M_{3}}{2},\frac{M_{2}+\sqrt{3} M_{3}}{2},-M_{1})}
  \MOOJointRow{\{C_{2\perp}\Theta\mathbin{\Vert} \sigma_{d3}\}}{(\frac{n_{x}-\sqrt{3} n_{y}}{2},\frac{-\sqrt{3} n_{x}-n_{y}}{2},n_{z})}{-A}{B}{(\frac{-\sqrt{3} P_{2}+P_{3}}{2},\frac{-P_{2}-\sqrt{3} P_{3}}{2},P_{1})}{(\frac{-\sqrt{3} M_{2}+M_{3}}{2},\frac{-M_{2}-\sqrt{3} M_{3}}{2},M_{1})}
  \MOOJointRow{\{C_{2\perp}\Theta\mathbin{\Vert} \sigma_{x}\}}{(-n_{x},n_{y},n_{z})}{-A}{B}{(-P_{3},P_{2},P_{1})}{(-M_{3},M_{2},M_{1})}
  \MOOJointRow{\{C_{2\perp}\Theta\mathbin{\Vert} \sigma_{d2}\}}{(\frac{n_{x}+\sqrt{3} n_{y}}{2},\frac{\sqrt{3} n_{x}-n_{y}}{2},n_{z})}{-A}{B}{(\frac{\sqrt{3} P_{2}+P_{3}}{2},\frac{-P_{2}+\sqrt{3} P_{3}}{2},P_{1})}{(\frac{\sqrt{3} M_{2}+M_{3}}{2},\frac{-M_{2}+\sqrt{3} M_{3}}{2},M_{1})}
}
\MOOJointEndTable

\MOOJointTable{Wyckoff MOOs and tensorial forms for \mbox{\texttt{157.1.2.1.L}}, \mbox{\texttt{159.1.2.1.L}}, \mbox{\texttt{160.1.2.1.L}}, \mbox{\texttt{161.1.2.1.L}}}{tab:magnetic-orientation-099,tab:magnetic-orientation-102,tab:moo-responses-099,tab:moo-responses-102}
\MOOJointClass{2}{a}{\(G_{a}=\bigl\{\)\(\{E\mathbin{\Vert} E\}\),\allowbreak{} \(\{E\mathbin{\Vert} C_{3}^{+}\}\),\allowbreak{} \(\{E\mathbin{\Vert} C_{3}^{-}\}\),\allowbreak{} \(\{C_{2\perp}\mathbin{\Vert} \sigma_{d3}\}\),\allowbreak{} \(\{C_{2\perp}\mathbin{\Vert} \sigma_{x}\}\),\allowbreak{} \(\{C_{2\perp}\mathbin{\Vert} \sigma_{d2}\}\)\(\bigr\}\)}{
  \MOOJointRow{\{E\mathbin{\Vert} E\}}{(0,0,1)}{0}{0}{(0,0,P_{1})}{(0,0,0)}
  \MOOJointRow{\{\Theta\mathbin{\Vert} \sigma_{d3}\}}{(0,0,-1)}{0}{0}{(0,0,P_{1})}{(0,0,0)}
}
\MOOJointClass{6}{b}{\(G_{b}=\bigl\{\)\(\{E\mathbin{\Vert} E\}\),\allowbreak{} \(\{\Theta\mathbin{\Vert} \sigma_{d3}\}\)\(\bigr\}\)}{
  \MOOJointRow{\{E\mathbin{\Vert} E\}}{(1,\sqrt{3},0)}{0}{B}{(-\sqrt{3} P_{2},P_{2},P_{1})}{(-\sqrt{3} M_{2},M_{2},M_{1})}
  \MOOJointRow{\{E\mathbin{\Vert} C_{3}^{+}\}}{(-2,0,0)}{0}{B}{(0,-2 P_{2},P_{1})}{(0,-2 M_{2},M_{1})}
  \MOOJointRow{\{E\mathbin{\Vert} C_{3}^{-}\}}{(1,-\sqrt{3},0)}{0}{B}{(\sqrt{3} P_{2},P_{2},P_{1})}{(\sqrt{3} M_{2},M_{2},M_{1})}
  \MOOJointRow{\{C_{2\perp}\Theta\mathbin{\Vert} E\}}{(-1,-\sqrt{3},0)}{0}{-B}{(-\sqrt{3} P_{2},P_{2},P_{1})}{(\sqrt{3} M_{2},-M_{2},-M_{1})}
  \MOOJointRow{\{C_{2\perp}\Theta\mathbin{\Vert} C_{3}^{+}\}}{(2,0,0)}{0}{-B}{(0,-2 P_{2},P_{1})}{(0,2 M_{2},-M_{1})}
  \MOOJointRow{\{C_{2\perp}\Theta\mathbin{\Vert} C_{3}^{-}\}}{(-1,\sqrt{3},0)}{0}{-B}{(\sqrt{3} P_{2},P_{2},P_{1})}{(-\sqrt{3} M_{2},-M_{2},-M_{1})}
}
\MOOJointClass{6}{c}{\(G_{c}=\bigl\{\)\(\{E\mathbin{\Vert} E\}\),\allowbreak{} \(\{C_{2\perp}\mathbin{\Vert} \sigma_{d3}\}\)\(\bigr\}\)}{
  \MOOJointRow{\{E\mathbin{\Vert} E\}}{(\sqrt{3} n_{x},-n_{x},n_{z})}{0}{0}{(-\sqrt{3} P_{2},P_{2},P_{1})}{(\frac{M_{1}}{\sqrt{3}},M_{1},0)}
  \MOOJointRow{\{E\mathbin{\Vert} C_{3}^{+}\}}{(0,2 n_{x},n_{z})}{0}{0}{(0,-2 P_{2},P_{1})}{(\frac{-2 M_{1}}{\sqrt{3}},0,0)}
  \MOOJointRow{\{E\mathbin{\Vert} C_{3}^{-}\}}{(-\sqrt{3} n_{x},-n_{x},n_{z})}{0}{0}{(\sqrt{3} P_{2},P_{2},P_{1})}{(\frac{M_{1}}{\sqrt{3}},-M_{1},0)}
  \MOOJointRow{\{\Theta\mathbin{\Vert} \sigma_{d3}\}}{(-\sqrt{3} n_{x},n_{x},-n_{z})}{0}{0}{(-\sqrt{3} P_{2},P_{2},P_{1})}{(-\frac{M_{1}}{\sqrt{3}},-M_{1},0)}
  \MOOJointRow{\{\Theta\mathbin{\Vert} \sigma_{x}\}}{(\sqrt{3} n_{x},n_{x},-n_{z})}{0}{0}{(\sqrt{3} P_{2},P_{2},P_{1})}{(-\frac{M_{1}}{\sqrt{3}},M_{1},0)}
  \MOOJointRow{\{\Theta\mathbin{\Vert} \sigma_{d2}\}}{(0,-2 n_{x},-n_{z})}{0}{0}{(0,-2 P_{2},P_{1})}{(\frac{2 M_{1}}{\sqrt{3}},0,0)}
}
\MOOJointClass{12}{d}{\(G_{d}=\bigl\{\)\(\{E\mathbin{\Vert} E\}\)\(\bigr\}\)}{
  \MOOJointRow{\{E\mathbin{\Vert} E\}}{(n_{x},n_{y},n_{z})}{A}{B}{(P_{3},P_{2},P_{1})}{(M_{3},M_{2},M_{1})}
  \MOOJointRow{\{E\mathbin{\Vert} C_{3}^{+}\}}{(\frac{-n_{x}-\sqrt{3} n_{y}}{2},\frac{\sqrt{3} n_{x}-n_{y}}{2},n_{z})}{A}{B}{(\frac{-\sqrt{3} P_{2}-P_{3}}{2},\frac{-P_{2}+\sqrt{3} P_{3}}{2},P_{1})}{(\frac{-\sqrt{3} M_{2}-M_{3}}{2},\frac{-M_{2}+\sqrt{3} M_{3}}{2},M_{1})}
  \MOOJointRow{\{E\mathbin{\Vert} C_{3}^{-}\}}{(\frac{-n_{x}+\sqrt{3} n_{y}}{2},\frac{-\sqrt{3} n_{x}-n_{y}}{2},n_{z})}{A}{B}{(\frac{\sqrt{3} P_{2}-P_{3}}{2},\frac{-P_{2}-\sqrt{3} P_{3}}{2},P_{1})}{(\frac{\sqrt{3} M_{2}-M_{3}}{2},\frac{-M_{2}-\sqrt{3} M_{3}}{2},M_{1})}
  \MOOJointRow{\{\Theta\mathbin{\Vert} \sigma_{d3}\}}{(\frac{-n_{x}+\sqrt{3} n_{y}}{2},\frac{\sqrt{3} n_{x}+n_{y}}{2},-n_{z})}{-A}{B}{(\frac{-\sqrt{3} P_{2}+P_{3}}{2},\frac{-P_{2}-\sqrt{3} P_{3}}{2},P_{1})}{(\frac{-\sqrt{3} M_{2}+M_{3}}{2},\frac{-M_{2}-\sqrt{3} M_{3}}{2},M_{1})}
  \MOOJointRow{\{\Theta\mathbin{\Vert} \sigma_{x}\}}{(n_{x},-n_{y},-n_{z})}{-A}{B}{(-P_{3},P_{2},P_{1})}{(-M_{3},M_{2},M_{1})}
  \MOOJointRow{\{\Theta\mathbin{\Vert} \sigma_{d2}\}}{(\frac{-n_{x}-\sqrt{3} n_{y}}{2},\frac{-\sqrt{3} n_{x}+n_{y}}{2},-n_{z})}{-A}{B}{(\frac{\sqrt{3} P_{2}+P_{3}}{2},\frac{-P_{2}+\sqrt{3} P_{3}}{2},P_{1})}{(\frac{\sqrt{3} M_{2}+M_{3}}{2},\frac{-M_{2}+\sqrt{3} M_{3}}{2},M_{1})}
  \MOOJointRow{\{C_{2\perp}\Theta\mathbin{\Vert} E\}}{(-n_{x},-n_{y},-n_{z})}{A}{-B}{(P_{3},P_{2},P_{1})}{(-M_{3},-M_{2},-M_{1})}
  \MOOJointRow{\{C_{2\perp}\Theta\mathbin{\Vert} C_{3}^{+}\}}{(\frac{n_{x}+\sqrt{3} n_{y}}{2},\frac{-\sqrt{3} n_{x}+n_{y}}{2},-n_{z})}{A}{-B}{(\frac{-\sqrt{3} P_{2}-P_{3}}{2},\frac{-P_{2}+\sqrt{3} P_{3}}{2},P_{1})}{(\frac{\sqrt{3} M_{2}+M_{3}}{2},\frac{M_{2}-\sqrt{3} M_{3}}{2},-M_{1})}
  \MOOJointRow{\{C_{2\perp}\Theta\mathbin{\Vert} C_{3}^{-}\}}{(\frac{n_{x}-\sqrt{3} n_{y}}{2},\frac{\sqrt{3} n_{x}+n_{y}}{2},-n_{z})}{A}{-B}{(\frac{\sqrt{3} P_{2}-P_{3}}{2},\frac{-P_{2}-\sqrt{3} P_{3}}{2},P_{1})}{(\frac{-\sqrt{3} M_{2}+M_{3}}{2},\frac{M_{2}+\sqrt{3} M_{3}}{2},-M_{1})}
  \MOOJointRow{\{C_{2\perp}\mathbin{\Vert} \sigma_{d3}\}}{(\frac{n_{x}-\sqrt{3} n_{y}}{2},\frac{-\sqrt{3} n_{x}-n_{y}}{2},n_{z})}{-A}{-B}{(\frac{-\sqrt{3} P_{2}+P_{3}}{2},\frac{-P_{2}-\sqrt{3} P_{3}}{2},P_{1})}{(\frac{\sqrt{3} M_{2}-M_{3}}{2},\frac{M_{2}+\sqrt{3} M_{3}}{2},-M_{1})}
  \MOOJointRow{\{C_{2\perp}\mathbin{\Vert} \sigma_{x}\}}{(-n_{x},n_{y},n_{z})}{-A}{-B}{(-P_{3},P_{2},P_{1})}{(M_{3},-M_{2},-M_{1})}
  \MOOJointRow{\{C_{2\perp}\mathbin{\Vert} \sigma_{d2}\}}{(\frac{n_{x}+\sqrt{3} n_{y}}{2},\frac{\sqrt{3} n_{x}-n_{y}}{2},n_{z})}{-A}{-B}{(\frac{\sqrt{3} P_{2}+P_{3}}{2},\frac{-P_{2}+\sqrt{3} P_{3}}{2},P_{1})}{(\frac{-\sqrt{3} M_{2}-M_{3}}{2},\frac{M_{2}-\sqrt{3} M_{3}}{2},-M_{1})}
}
\MOOJointEndTable

\MOOJointTable{Wyckoff MOOs and tensorial forms for \mbox{\texttt{157.2.1.1.L}}, \mbox{\texttt{157.2.1.2.L}}, \mbox{\texttt{160.2.1.1.L}}, \mbox{\texttt{160.2.1.2.L}}}{tab:magnetic-orientation-100,tab:magnetic-orientation-103,tab:moo-responses-100,tab:moo-responses-103}
\MOOJointClass{2}{a}{\(G_{a}=\bigl\{\)\(\{E\mathbin{\Vert} E\}\),\allowbreak{} \(\{E\mathbin{\Vert} C_{3}^{+}\}\),\allowbreak{} \(\{E\mathbin{\Vert} C_{3}^{-}\}\),\allowbreak{} \(\{\Theta\mathbin{\Vert} E\}\),\allowbreak{} \(\{\Theta\mathbin{\Vert} C_{3}^{+}\}\),\allowbreak{} \(\{\Theta\mathbin{\Vert} C_{3}^{-}\}\),\allowbreak{} \(\{C_{2\perp}\Theta\mathbin{\Vert} \sigma_{d3}\}\),\allowbreak{} \(\{C_{2\perp}\Theta\mathbin{\Vert} \sigma_{x}\}\),\allowbreak{} \(\{C_{2\perp}\Theta\mathbin{\Vert} \sigma_{d2}\}\),\allowbreak{} \(\{C_{2\perp}\mathbin{\Vert} \sigma_{d3}\}\),\allowbreak{} \(\{C_{2\perp}\mathbin{\Vert} \sigma_{x}\}\),\allowbreak{} \(\{C_{2\perp}\mathbin{\Vert} \sigma_{d2}\}\)\(\bigr\}\)}{
  \MOOJointRow{\{E\mathbin{\Vert} E\}}{(0,0,1)}{0}{0}{(0,0,P_{1})}{(0,0,0)}
  \MOOJointRow{\{E\mathbin{\Vert} \sigma_{d3}\}}{(0,0,-1)}{0}{0}{(0,0,P_{1})}{(0,0,0)}
}
\MOOJointClass{6}{b}{\(G_{b}=\bigl\{\)\(\{E\mathbin{\Vert} E\}\),\allowbreak{} \(\{E\mathbin{\Vert} \sigma_{d3}\}\),\allowbreak{} \(\{\Theta\mathbin{\Vert} E\}\),\allowbreak{} \(\{\Theta\mathbin{\Vert} \sigma_{d3}\}\)\(\bigr\}\)}{
  \MOOJointRow{\{E\mathbin{\Vert} E\}}{(1,\sqrt{3},0)}{0}{0}{(-\sqrt{3} P_{2},P_{2},P_{1})}{(0,0,0)}
  \MOOJointRow{\{E\mathbin{\Vert} C_{3}^{+}\}}{(-2,0,0)}{0}{0}{(0,-2 P_{2},P_{1})}{(0,0,0)}
  \MOOJointRow{\{E\mathbin{\Vert} C_{3}^{-}\}}{(1,-\sqrt{3},0)}{0}{0}{(\sqrt{3} P_{2},P_{2},P_{1})}{(0,0,0)}
  \MOOJointRow{\{C_{2\perp}\Theta\mathbin{\Vert} E\}}{(-1,-\sqrt{3},0)}{0}{0}{(-\sqrt{3} P_{2},P_{2},P_{1})}{(0,0,0)}
  \MOOJointRow{\{C_{2\perp}\Theta\mathbin{\Vert} C_{3}^{+}\}}{(2,0,0)}{0}{0}{(0,-2 P_{2},P_{1})}{(0,0,0)}
  \MOOJointRow{\{C_{2\perp}\Theta\mathbin{\Vert} C_{3}^{-}\}}{(-1,\sqrt{3},0)}{0}{0}{(\sqrt{3} P_{2},P_{2},P_{1})}{(0,0,0)}
}
\MOOJointClass{6}{c}{\(G_{c}=\bigl\{\)\(\{E\mathbin{\Vert} E\}\),\allowbreak{} \(\{\Theta\mathbin{\Vert} E\}\),\allowbreak{} \(\{C_{2\perp}\Theta\mathbin{\Vert} \sigma_{d3}\}\),\allowbreak{} \(\{C_{2\perp}\mathbin{\Vert} \sigma_{d3}\}\)\(\bigr\}\)}{
  \MOOJointRow{\{E\mathbin{\Vert} E\}}{(\sqrt{3} n_{x},-n_{x},n_{z})}{0}{0}{(-\sqrt{3} P_{2},P_{2},P_{1})}{(0,0,0)}
  \MOOJointRow{\{E\mathbin{\Vert} C_{3}^{+}\}}{(0,2 n_{x},n_{z})}{0}{0}{(0,-2 P_{2},P_{1})}{(0,0,0)}
  \MOOJointRow{\{E\mathbin{\Vert} C_{3}^{-}\}}{(-\sqrt{3} n_{x},-n_{x},n_{z})}{0}{0}{(\sqrt{3} P_{2},P_{2},P_{1})}{(0,0,0)}
  \MOOJointRow{\{E\mathbin{\Vert} \sigma_{d3}\}}{(-\sqrt{3} n_{x},n_{x},-n_{z})}{0}{0}{(-\sqrt{3} P_{2},P_{2},P_{1})}{(0,0,0)}
  \MOOJointRow{\{E\mathbin{\Vert} \sigma_{x}\}}{(\sqrt{3} n_{x},n_{x},-n_{z})}{0}{0}{(\sqrt{3} P_{2},P_{2},P_{1})}{(0,0,0)}
  \MOOJointRow{\{E\mathbin{\Vert} \sigma_{d2}\}}{(0,-2 n_{x},-n_{z})}{0}{0}{(0,-2 P_{2},P_{1})}{(0,0,0)}
}
\MOOJointClass{12}{d}{\(G_{d}=\bigl\{\)\(\{E\mathbin{\Vert} E\}\),\allowbreak{} \(\{\Theta\mathbin{\Vert} E\}\)\(\bigr\}\)}{
  \MOOJointRow{\{E\mathbin{\Vert} E\}}{(n_{x},n_{y},n_{z})}{A}{0}{(P_{3},P_{2},P_{1})}{(0,0,0)}
  \MOOJointRow{\{E\mathbin{\Vert} C_{3}^{+}\}}{(\frac{-n_{x}-\sqrt{3} n_{y}}{2},\frac{\sqrt{3} n_{x}-n_{y}}{2},n_{z})}{A}{0}{(\frac{-\sqrt{3} P_{2}-P_{3}}{2},\frac{-P_{2}+\sqrt{3} P_{3}}{2},P_{1})}{(0,0,0)}
  \MOOJointRow{\{E\mathbin{\Vert} C_{3}^{-}\}}{(\frac{-n_{x}+\sqrt{3} n_{y}}{2},\frac{-\sqrt{3} n_{x}-n_{y}}{2},n_{z})}{A}{0}{(\frac{\sqrt{3} P_{2}-P_{3}}{2},\frac{-P_{2}-\sqrt{3} P_{3}}{2},P_{1})}{(0,0,0)}
  \MOOJointRow{\{E\mathbin{\Vert} \sigma_{d3}\}}{(\frac{-n_{x}+\sqrt{3} n_{y}}{2},\frac{\sqrt{3} n_{x}+n_{y}}{2},-n_{z})}{-A}{0}{(\frac{-\sqrt{3} P_{2}+P_{3}}{2},\frac{-P_{2}-\sqrt{3} P_{3}}{2},P_{1})}{(0,0,0)}
  \MOOJointRow{\{E\mathbin{\Vert} \sigma_{x}\}}{(n_{x},-n_{y},-n_{z})}{-A}{0}{(-P_{3},P_{2},P_{1})}{(0,0,0)}
  \MOOJointRow{\{E\mathbin{\Vert} \sigma_{d2}\}}{(\frac{-n_{x}-\sqrt{3} n_{y}}{2},\frac{-\sqrt{3} n_{x}+n_{y}}{2},-n_{z})}{-A}{0}{(\frac{\sqrt{3} P_{2}+P_{3}}{2},\frac{-P_{2}+\sqrt{3} P_{3}}{2},P_{1})}{(0,0,0)}
  \MOOJointRow{\{C_{2\perp}\Theta\mathbin{\Vert} E\}}{(-n_{x},-n_{y},-n_{z})}{A}{0}{(P_{3},P_{2},P_{1})}{(0,0,0)}
  \MOOJointRow{\{C_{2\perp}\Theta\mathbin{\Vert} C_{3}^{+}\}}{(\frac{n_{x}+\sqrt{3} n_{y}}{2},\frac{-\sqrt{3} n_{x}+n_{y}}{2},-n_{z})}{A}{0}{(\frac{-\sqrt{3} P_{2}-P_{3}}{2},\frac{-P_{2}+\sqrt{3} P_{3}}{2},P_{1})}{(0,0,0)}
  \MOOJointRow{\{C_{2\perp}\Theta\mathbin{\Vert} C_{3}^{-}\}}{(\frac{n_{x}-\sqrt{3} n_{y}}{2},\frac{\sqrt{3} n_{x}+n_{y}}{2},-n_{z})}{A}{0}{(\frac{\sqrt{3} P_{2}-P_{3}}{2},\frac{-P_{2}-\sqrt{3} P_{3}}{2},P_{1})}{(0,0,0)}
  \MOOJointRow{\{C_{2\perp}\Theta\mathbin{\Vert} \sigma_{d3}\}}{(\frac{n_{x}-\sqrt{3} n_{y}}{2},\frac{-\sqrt{3} n_{x}-n_{y}}{2},n_{z})}{-A}{0}{(\frac{-\sqrt{3} P_{2}+P_{3}}{2},\frac{-P_{2}-\sqrt{3} P_{3}}{2},P_{1})}{(0,0,0)}
  \MOOJointRow{\{C_{2\perp}\Theta\mathbin{\Vert} \sigma_{x}\}}{(-n_{x},n_{y},n_{z})}{-A}{0}{(-P_{3},P_{2},P_{1})}{(0,0,0)}
  \MOOJointRow{\{C_{2\perp}\Theta\mathbin{\Vert} \sigma_{d2}\}}{(\frac{n_{x}+\sqrt{3} n_{y}}{2},\frac{\sqrt{3} n_{x}-n_{y}}{2},n_{z})}{-A}{0}{(\frac{\sqrt{3} P_{2}+P_{3}}{2},\frac{-P_{2}+\sqrt{3} P_{3}}{2},P_{1})}{(0,0,0)}
}
\MOOJointEndTable

\MOOJointTable{Wyckoff MOOs and tensorial forms for \mbox{\texttt{162.1.1.1.L}}, \mbox{\texttt{163.1.1.1.L}}, \mbox{\texttt{166.1.1.1.L}}, \mbox{\texttt{167.1.1.1.L}}}{tab:magnetic-orientation-104,tab:magnetic-orientation-114,tab:moo-responses-104,tab:moo-responses-114}
\MOOJointClass{2}{a}{\(G_{a}=\bigl\{\)\(\{E\mathbin{\Vert} E\}\),\allowbreak{} \(\{E\mathbin{\Vert} C_{3}^{+}\}\),\allowbreak{} \(\{E\mathbin{\Vert} C_{3}^{-}\}\),\allowbreak{} \(\{E\mathbin{\Vert} I\}\),\allowbreak{} \(\{E\mathbin{\Vert} S_{6}^{-}\}\),\allowbreak{} \(\{E\mathbin{\Vert} S_{6}^{+}\}\),\allowbreak{} \(\{C_{2\perp}\Theta\mathbin{\Vert} C_{23}^{'}\}\),\allowbreak{} \(\{C_{2\perp}\Theta\mathbin{\Vert} C_{2x}\}\),\allowbreak{} \(\{C_{2\perp}\Theta\mathbin{\Vert} C_{22}^{'}\}\),\allowbreak{} \(\{C_{2\perp}\Theta\mathbin{\Vert} \sigma_{d3}\}\),\allowbreak{} \(\{C_{2\perp}\Theta\mathbin{\Vert} \sigma_{x}\}\),\allowbreak{} \(\{C_{2\perp}\Theta\mathbin{\Vert} \sigma_{d2}\}\)\(\bigr\}\)}{
  \MOOJointRow{\{E\mathbin{\Vert} E\}}{(0,0,1)}{0}{0}{(0,0,0)}{(0,0,M_{1})}
  \MOOJointRow{\{E\mathbin{\Vert} C_{23}^{'}\}}{(0,0,-1)}{0}{0}{(0,0,0)}{(0,0,-M_{1})}
}
\MOOJointClass{6}{b}{\(G_{b}=\bigl\{\)\(\{E\mathbin{\Vert} E\}\),\allowbreak{} \(\{E\mathbin{\Vert} C_{23}^{'}\}\),\allowbreak{} \(\{E\mathbin{\Vert} I\}\),\allowbreak{} \(\{E\mathbin{\Vert} \sigma_{d3}\}\)\(\bigr\}\)}{
  \MOOJointRow{\{E\mathbin{\Vert} E\}}{(1,\sqrt{3},0)}{0}{0}{(0,0,0)}{(\frac{M_{1}}{\sqrt{3}},M_{1},0)}
  \MOOJointRow{\{E\mathbin{\Vert} C_{3}^{+}\}}{(-2,0,0)}{0}{0}{(0,0,0)}{(\frac{-2 M_{1}}{\sqrt{3}},0,0)}
  \MOOJointRow{\{E\mathbin{\Vert} C_{3}^{-}\}}{(1,-\sqrt{3},0)}{0}{0}{(0,0,0)}{(\frac{M_{1}}{\sqrt{3}},-M_{1},0)}
  \MOOJointRow{\{C_{2\perp}\Theta\mathbin{\Vert} E\}}{(-1,-\sqrt{3},0)}{0}{0}{(0,0,0)}{(-\frac{M_{1}}{\sqrt{3}},-M_{1},0)}
  \MOOJointRow{\{C_{2\perp}\Theta\mathbin{\Vert} C_{3}^{+}\}}{(2,0,0)}{0}{0}{(0,0,0)}{(\frac{2 M_{1}}{\sqrt{3}},0,0)}
  \MOOJointRow{\{C_{2\perp}\Theta\mathbin{\Vert} C_{3}^{-}\}}{(-1,\sqrt{3},0)}{0}{0}{(0,0,0)}{(-\frac{M_{1}}{\sqrt{3}},M_{1},0)}
}
\MOOJointClass{6}{c}{\(G_{c}=\bigl\{\)\(\{E\mathbin{\Vert} E\}\),\allowbreak{} \(\{E\mathbin{\Vert} I\}\),\allowbreak{} \(\{C_{2\perp}\Theta\mathbin{\Vert} C_{23}^{'}\}\),\allowbreak{} \(\{C_{2\perp}\Theta\mathbin{\Vert} \sigma_{d3}\}\)\(\bigr\}\)}{
  \MOOJointRow{\{E\mathbin{\Vert} E\}}{(\sqrt{3} n_{x},-n_{x},n_{z})}{0}{0}{(0,0,0)}{(-\sqrt{3} M_{2},M_{2},M_{1})}
  \MOOJointRow{\{E\mathbin{\Vert} C_{3}^{+}\}}{(0,2 n_{x},n_{z})}{0}{0}{(0,0,0)}{(0,-2 M_{2},M_{1})}
  \MOOJointRow{\{E\mathbin{\Vert} C_{3}^{-}\}}{(-\sqrt{3} n_{x},-n_{x},n_{z})}{0}{0}{(0,0,0)}{(\sqrt{3} M_{2},M_{2},M_{1})}
  \MOOJointRow{\{E\mathbin{\Vert} C_{23}^{'}\}}{(-\sqrt{3} n_{x},n_{x},-n_{z})}{0}{0}{(0,0,0)}{(\sqrt{3} M_{2},-M_{2},-M_{1})}
  \MOOJointRow{\{E\mathbin{\Vert} C_{2x}\}}{(\sqrt{3} n_{x},n_{x},-n_{z})}{0}{0}{(0,0,0)}{(-\sqrt{3} M_{2},-M_{2},-M_{1})}
  \MOOJointRow{\{E\mathbin{\Vert} C_{22}^{'}\}}{(0,-2 n_{x},-n_{z})}{0}{0}{(0,0,0)}{(0,2 M_{2},-M_{1})}
}
\MOOJointClass{12}{d}{\(G_{d}=\bigl\{\)\(\{E\mathbin{\Vert} E\}\),\allowbreak{} \(\{E\mathbin{\Vert} I\}\)\(\bigr\}\)}{
  \MOOJointRow{\{E\mathbin{\Vert} E\}}{(n_{x},n_{y},n_{z})}{0}{0}{(0,0,0)}{(M_{3},M_{2},M_{1})}
  \MOOJointRow{\{E\mathbin{\Vert} C_{3}^{+}\}}{(\frac{-n_{x}-\sqrt{3} n_{y}}{2},\frac{\sqrt{3} n_{x}-n_{y}}{2},n_{z})}{0}{0}{(0,0,0)}{(\frac{-\sqrt{3} M_{2}-M_{3}}{2},\frac{-M_{2}+\sqrt{3} M_{3}}{2},M_{1})}
  \MOOJointRow{\{E\mathbin{\Vert} C_{3}^{-}\}}{(\frac{-n_{x}+\sqrt{3} n_{y}}{2},\frac{-\sqrt{3} n_{x}-n_{y}}{2},n_{z})}{0}{0}{(0,0,0)}{(\frac{\sqrt{3} M_{2}-M_{3}}{2},\frac{-M_{2}-\sqrt{3} M_{3}}{2},M_{1})}
  \MOOJointRow{\{E\mathbin{\Vert} C_{23}^{'}\}}{(\frac{-n_{x}+\sqrt{3} n_{y}}{2},\frac{\sqrt{3} n_{x}+n_{y}}{2},-n_{z})}{0}{0}{(0,0,0)}{(\frac{\sqrt{3} M_{2}-M_{3}}{2},\frac{M_{2}+\sqrt{3} M_{3}}{2},-M_{1})}
  \MOOJointRow{\{E\mathbin{\Vert} C_{2x}\}}{(n_{x},-n_{y},-n_{z})}{0}{0}{(0,0,0)}{(M_{3},-M_{2},-M_{1})}
  \MOOJointRow{\{E\mathbin{\Vert} C_{22}^{'}\}}{(\frac{-n_{x}-\sqrt{3} n_{y}}{2},\frac{-\sqrt{3} n_{x}+n_{y}}{2},-n_{z})}{0}{0}{(0,0,0)}{(\frac{-\sqrt{3} M_{2}-M_{3}}{2},\frac{M_{2}-\sqrt{3} M_{3}}{2},-M_{1})}
  \MOOJointRow{\{C_{2\perp}\Theta\mathbin{\Vert} E\}}{(-n_{x},-n_{y},-n_{z})}{0}{0}{(0,0,0)}{(-M_{3},-M_{2},-M_{1})}
  \MOOJointRow{\{C_{2\perp}\Theta\mathbin{\Vert} C_{3}^{+}\}}{(\frac{n_{x}+\sqrt{3} n_{y}}{2},\frac{-\sqrt{3} n_{x}+n_{y}}{2},-n_{z})}{0}{0}{(0,0,0)}{(\frac{\sqrt{3} M_{2}+M_{3}}{2},\frac{M_{2}-\sqrt{3} M_{3}}{2},-M_{1})}
  \MOOJointRow{\{C_{2\perp}\Theta\mathbin{\Vert} C_{3}^{-}\}}{(\frac{n_{x}-\sqrt{3} n_{y}}{2},\frac{\sqrt{3} n_{x}+n_{y}}{2},-n_{z})}{0}{0}{(0,0,0)}{(\frac{-\sqrt{3} M_{2}+M_{3}}{2},\frac{M_{2}+\sqrt{3} M_{3}}{2},-M_{1})}
  \MOOJointRow{\{C_{2\perp}\Theta\mathbin{\Vert} C_{23}^{'}\}}{(\frac{n_{x}-\sqrt{3} n_{y}}{2},\frac{-\sqrt{3} n_{x}-n_{y}}{2},n_{z})}{0}{0}{(0,0,0)}{(\frac{-\sqrt{3} M_{2}+M_{3}}{2},\frac{-M_{2}-\sqrt{3} M_{3}}{2},M_{1})}
  \MOOJointRow{\{C_{2\perp}\Theta\mathbin{\Vert} C_{2x}\}}{(-n_{x},n_{y},n_{z})}{0}{0}{(0,0,0)}{(-M_{3},M_{2},M_{1})}
  \MOOJointRow{\{C_{2\perp}\Theta\mathbin{\Vert} C_{22}^{'}\}}{(\frac{n_{x}+\sqrt{3} n_{y}}{2},\frac{\sqrt{3} n_{x}-n_{y}}{2},n_{z})}{0}{0}{(0,0,0)}{(\frac{\sqrt{3} M_{2}+M_{3}}{2},\frac{-M_{2}+\sqrt{3} M_{3}}{2},M_{1})}
}
\MOOJointEndTable

\MOOJointTable{Wyckoff MOOs and tensorial forms for \mbox{\texttt{162.1.2.1.L}}, \mbox{\texttt{163.1.2.1.L}}, \mbox{\texttt{166.1.2.1.L}}, \mbox{\texttt{167.1.2.1.L}}}{tab:magnetic-orientation-105,tab:magnetic-orientation-115,tab:moo-responses-105,tab:moo-responses-115}
\MOOJointClass{2}{a}{\(G_{a}=\bigl\{\)\(\{E\mathbin{\Vert} E\}\),\allowbreak{} \(\{E\mathbin{\Vert} C_{3}^{+}\}\),\allowbreak{} \(\{E\mathbin{\Vert} C_{3}^{-}\}\),\allowbreak{} \(\{\Theta\mathbin{\Vert} I\}\),\allowbreak{} \(\{\Theta\mathbin{\Vert} S_{6}^{-}\}\),\allowbreak{} \(\{\Theta\mathbin{\Vert} S_{6}^{+}\}\),\allowbreak{} \(\{C_{2\perp}\Theta\mathbin{\Vert} \sigma_{d3}\}\),\allowbreak{} \(\{C_{2\perp}\Theta\mathbin{\Vert} \sigma_{x}\}\),\allowbreak{} \(\{C_{2\perp}\Theta\mathbin{\Vert} \sigma_{d2}\}\),\allowbreak{} \(\{C_{2\perp}\mathbin{\Vert} C_{23}^{'}\}\),\allowbreak{} \(\{C_{2\perp}\mathbin{\Vert} C_{2x}\}\),\allowbreak{} \(\{C_{2\perp}\mathbin{\Vert} C_{22}^{'}\}\)\(\bigr\}\)}{
  \MOOJointRow{\{E\mathbin{\Vert} E\}}{(0,0,1)}{0}{B}{(0,0,0)}{(0,0,0)}
  \MOOJointRow{\{E\mathbin{\Vert} \sigma_{d3}\}}{(0,0,-1)}{0}{-B}{(0,0,0)}{(0,0,0)}
}
\MOOJointClass{6}{b}{\(G_{b}=\bigl\{\)\(\{E\mathbin{\Vert} E\}\),\allowbreak{} \(\{E\mathbin{\Vert} \sigma_{d3}\}\),\allowbreak{} \(\{\Theta\mathbin{\Vert} C_{23}^{'}\}\),\allowbreak{} \(\{\Theta\mathbin{\Vert} I\}\)\(\bigr\}\)}{
  \MOOJointRow{\{E\mathbin{\Vert} E\}}{(1,\sqrt{3},0)}{0}{0}{(0,0,0)}{(0,0,0)}
  \MOOJointRow{\{E\mathbin{\Vert} C_{3}^{+}\}}{(-2,0,0)}{0}{0}{(0,0,0)}{(0,0,0)}
  \MOOJointRow{\{E\mathbin{\Vert} C_{3}^{-}\}}{(1,-\sqrt{3},0)}{0}{0}{(0,0,0)}{(0,0,0)}
  \MOOJointRow{\{C_{2\perp}\Theta\mathbin{\Vert} E\}}{(-1,-\sqrt{3},0)}{0}{0}{(0,0,0)}{(0,0,0)}
  \MOOJointRow{\{C_{2\perp}\Theta\mathbin{\Vert} C_{3}^{+}\}}{(2,0,0)}{0}{0}{(0,0,0)}{(0,0,0)}
  \MOOJointRow{\{C_{2\perp}\Theta\mathbin{\Vert} C_{3}^{-}\}}{(-1,\sqrt{3},0)}{0}{0}{(0,0,0)}{(0,0,0)}
}
\MOOJointClass{6}{c}{\(G_{c}=\bigl\{\)\(\{E\mathbin{\Vert} E\}\),\allowbreak{} \(\{\Theta\mathbin{\Vert} I\}\),\allowbreak{} \(\{C_{2\perp}\Theta\mathbin{\Vert} \sigma_{d3}\}\),\allowbreak{} \(\{C_{2\perp}\mathbin{\Vert} C_{23}^{'}\}\)\(\bigr\}\)}{
  \MOOJointRow{\{E\mathbin{\Vert} E\}}{(\sqrt{3} n_{x},-n_{x},n_{z})}{0}{B}{(0,0,0)}{(0,0,0)}
  \MOOJointRow{\{E\mathbin{\Vert} C_{3}^{+}\}}{(0,2 n_{x},n_{z})}{0}{B}{(0,0,0)}{(0,0,0)}
  \MOOJointRow{\{E\mathbin{\Vert} C_{3}^{-}\}}{(-\sqrt{3} n_{x},-n_{x},n_{z})}{0}{B}{(0,0,0)}{(0,0,0)}
  \MOOJointRow{\{E\mathbin{\Vert} \sigma_{d3}\}}{(-\sqrt{3} n_{x},n_{x},-n_{z})}{0}{-B}{(0,0,0)}{(0,0,0)}
  \MOOJointRow{\{E\mathbin{\Vert} \sigma_{x}\}}{(\sqrt{3} n_{x},n_{x},-n_{z})}{0}{-B}{(0,0,0)}{(0,0,0)}
  \MOOJointRow{\{E\mathbin{\Vert} \sigma_{d2}\}}{(0,-2 n_{x},-n_{z})}{0}{-B}{(0,0,0)}{(0,0,0)}
}
\MOOJointClass{12}{d}{\(G_{d}=\bigl\{\)\(\{E\mathbin{\Vert} E\}\),\allowbreak{} \(\{\Theta\mathbin{\Vert} I\}\)\(\bigr\}\)}{
  \MOOJointRow{\{E\mathbin{\Vert} E\}}{(n_{x},n_{y},n_{z})}{0}{B}{(0,0,0)}{(0,0,0)}
  \MOOJointRow{\{E\mathbin{\Vert} C_{3}^{+}\}}{(\frac{-n_{x}-\sqrt{3} n_{y}}{2},\frac{\sqrt{3} n_{x}-n_{y}}{2},n_{z})}{0}{B}{(0,0,0)}{(0,0,0)}
  \MOOJointRow{\{E\mathbin{\Vert} C_{3}^{-}\}}{(\frac{-n_{x}+\sqrt{3} n_{y}}{2},\frac{-\sqrt{3} n_{x}-n_{y}}{2},n_{z})}{0}{B}{(0,0,0)}{(0,0,0)}
  \MOOJointRow{\{E\mathbin{\Vert} \sigma_{d3}\}}{(\frac{-n_{x}+\sqrt{3} n_{y}}{2},\frac{\sqrt{3} n_{x}+n_{y}}{2},-n_{z})}{0}{-B}{(0,0,0)}{(0,0,0)}
  \MOOJointRow{\{E\mathbin{\Vert} \sigma_{x}\}}{(n_{x},-n_{y},-n_{z})}{0}{-B}{(0,0,0)}{(0,0,0)}
  \MOOJointRow{\{E\mathbin{\Vert} \sigma_{d2}\}}{(\frac{-n_{x}-\sqrt{3} n_{y}}{2},\frac{-\sqrt{3} n_{x}+n_{y}}{2},-n_{z})}{0}{-B}{(0,0,0)}{(0,0,0)}
  \MOOJointRow{\{C_{2\perp}\Theta\mathbin{\Vert} E\}}{(-n_{x},-n_{y},-n_{z})}{0}{-B}{(0,0,0)}{(0,0,0)}
  \MOOJointRow{\{C_{2\perp}\Theta\mathbin{\Vert} C_{3}^{+}\}}{(\frac{n_{x}+\sqrt{3} n_{y}}{2},\frac{-\sqrt{3} n_{x}+n_{y}}{2},-n_{z})}{0}{-B}{(0,0,0)}{(0,0,0)}
  \MOOJointRow{\{C_{2\perp}\Theta\mathbin{\Vert} C_{3}^{-}\}}{(\frac{n_{x}-\sqrt{3} n_{y}}{2},\frac{\sqrt{3} n_{x}+n_{y}}{2},-n_{z})}{0}{-B}{(0,0,0)}{(0,0,0)}
  \MOOJointRow{\{C_{2\perp}\Theta\mathbin{\Vert} \sigma_{d3}\}}{(\frac{n_{x}-\sqrt{3} n_{y}}{2},\frac{-\sqrt{3} n_{x}-n_{y}}{2},n_{z})}{0}{B}{(0,0,0)}{(0,0,0)}
  \MOOJointRow{\{C_{2\perp}\Theta\mathbin{\Vert} \sigma_{x}\}}{(-n_{x},n_{y},n_{z})}{0}{B}{(0,0,0)}{(0,0,0)}
  \MOOJointRow{\{C_{2\perp}\Theta\mathbin{\Vert} \sigma_{d2}\}}{(\frac{n_{x}+\sqrt{3} n_{y}}{2},\frac{\sqrt{3} n_{x}-n_{y}}{2},n_{z})}{0}{B}{(0,0,0)}{(0,0,0)}
}
\MOOJointEndTable

\MOOJointTable{Wyckoff MOOs and tensorial forms for \mbox{\texttt{162.1.2.2.L}}, \mbox{\texttt{163.1.2.2.L}}, \mbox{\texttt{166.1.2.2.L}}, \mbox{\texttt{167.1.2.2.L}}}{tab:magnetic-orientation-106,tab:magnetic-orientation-116,tab:moo-responses-106,tab:moo-responses-116}
\MOOJointClass{2}{a}{\(G_{a}=\bigl\{\)\(\{E\mathbin{\Vert} E\}\),\allowbreak{} \(\{E\mathbin{\Vert} C_{3}^{+}\}\),\allowbreak{} \(\{E\mathbin{\Vert} C_{3}^{-}\}\),\allowbreak{} \(\{\Theta\mathbin{\Vert} I\}\),\allowbreak{} \(\{\Theta\mathbin{\Vert} S_{6}^{-}\}\),\allowbreak{} \(\{\Theta\mathbin{\Vert} S_{6}^{+}\}\),\allowbreak{} \(\{C_{2\perp}\Theta\mathbin{\Vert} C_{23}^{'}\}\),\allowbreak{} \(\{C_{2\perp}\Theta\mathbin{\Vert} C_{2x}\}\),\allowbreak{} \(\{C_{2\perp}\Theta\mathbin{\Vert} C_{22}^{'}\}\),\allowbreak{} \(\{C_{2\perp}\mathbin{\Vert} \sigma_{d3}\}\),\allowbreak{} \(\{C_{2\perp}\mathbin{\Vert} \sigma_{x}\}\),\allowbreak{} \(\{C_{2\perp}\mathbin{\Vert} \sigma_{d2}\}\)\(\bigr\}\)}{
  \MOOJointRow{\{E\mathbin{\Vert} E\}}{(0,0,1)}{0}{0}{(0,0,0)}{(0,0,0)}
  \MOOJointRow{\{E\mathbin{\Vert} C_{23}^{'}\}}{(0,0,-1)}{0}{0}{(0,0,0)}{(0,0,0)}
}
\MOOJointClass{6}{b}{\(G_{b}=\bigl\{\)\(\{E\mathbin{\Vert} E\}\),\allowbreak{} \(\{E\mathbin{\Vert} C_{23}^{'}\}\),\allowbreak{} \(\{\Theta\mathbin{\Vert} I\}\),\allowbreak{} \(\{\Theta\mathbin{\Vert} \sigma_{d3}\}\)\(\bigr\}\)}{
  \MOOJointRow{\{E\mathbin{\Vert} E\}}{(1,\sqrt{3},0)}{0}{B}{(0,0,0)}{(0,0,0)}
  \MOOJointRow{\{E\mathbin{\Vert} C_{3}^{+}\}}{(-2,0,0)}{0}{B}{(0,0,0)}{(0,0,0)}
  \MOOJointRow{\{E\mathbin{\Vert} C_{3}^{-}\}}{(1,-\sqrt{3},0)}{0}{B}{(0,0,0)}{(0,0,0)}
  \MOOJointRow{\{C_{2\perp}\Theta\mathbin{\Vert} E\}}{(-1,-\sqrt{3},0)}{0}{-B}{(0,0,0)}{(0,0,0)}
  \MOOJointRow{\{C_{2\perp}\Theta\mathbin{\Vert} C_{3}^{+}\}}{(2,0,0)}{0}{-B}{(0,0,0)}{(0,0,0)}
  \MOOJointRow{\{C_{2\perp}\Theta\mathbin{\Vert} C_{3}^{-}\}}{(-1,\sqrt{3},0)}{0}{-B}{(0,0,0)}{(0,0,0)}
}
\MOOJointClass{6}{c}{\(G_{c}=\bigl\{\)\(\{E\mathbin{\Vert} E\}\),\allowbreak{} \(\{\Theta\mathbin{\Vert} I\}\),\allowbreak{} \(\{C_{2\perp}\Theta\mathbin{\Vert} C_{23}^{'}\}\),\allowbreak{} \(\{C_{2\perp}\mathbin{\Vert} \sigma_{d3}\}\)\(\bigr\}\)}{
  \MOOJointRow{\{E\mathbin{\Vert} E\}}{(\sqrt{3} n_{x},-n_{x},n_{z})}{0}{0}{(0,0,0)}{(0,0,0)}
  \MOOJointRow{\{E\mathbin{\Vert} C_{3}^{+}\}}{(0,2 n_{x},n_{z})}{0}{0}{(0,0,0)}{(0,0,0)}
  \MOOJointRow{\{E\mathbin{\Vert} C_{3}^{-}\}}{(-\sqrt{3} n_{x},-n_{x},n_{z})}{0}{0}{(0,0,0)}{(0,0,0)}
  \MOOJointRow{\{E\mathbin{\Vert} C_{23}^{'}\}}{(-\sqrt{3} n_{x},n_{x},-n_{z})}{0}{0}{(0,0,0)}{(0,0,0)}
  \MOOJointRow{\{E\mathbin{\Vert} C_{2x}\}}{(\sqrt{3} n_{x},n_{x},-n_{z})}{0}{0}{(0,0,0)}{(0,0,0)}
  \MOOJointRow{\{E\mathbin{\Vert} C_{22}^{'}\}}{(0,-2 n_{x},-n_{z})}{0}{0}{(0,0,0)}{(0,0,0)}
}
\MOOJointClass{12}{d}{\(G_{d}=\bigl\{\)\(\{E\mathbin{\Vert} E\}\),\allowbreak{} \(\{\Theta\mathbin{\Vert} I\}\)\(\bigr\}\)}{
  \MOOJointRow{\{E\mathbin{\Vert} E\}}{(n_{x},n_{y},n_{z})}{0}{B}{(0,0,0)}{(0,0,0)}
  \MOOJointRow{\{E\mathbin{\Vert} C_{3}^{+}\}}{(\frac{-n_{x}-\sqrt{3} n_{y}}{2},\frac{\sqrt{3} n_{x}-n_{y}}{2},n_{z})}{0}{B}{(0,0,0)}{(0,0,0)}
  \MOOJointRow{\{E\mathbin{\Vert} C_{3}^{-}\}}{(\frac{-n_{x}+\sqrt{3} n_{y}}{2},\frac{-\sqrt{3} n_{x}-n_{y}}{2},n_{z})}{0}{B}{(0,0,0)}{(0,0,0)}
  \MOOJointRow{\{E\mathbin{\Vert} C_{23}^{'}\}}{(\frac{-n_{x}+\sqrt{3} n_{y}}{2},\frac{\sqrt{3} n_{x}+n_{y}}{2},-n_{z})}{0}{B}{(0,0,0)}{(0,0,0)}
  \MOOJointRow{\{E\mathbin{\Vert} C_{2x}\}}{(n_{x},-n_{y},-n_{z})}{0}{B}{(0,0,0)}{(0,0,0)}
  \MOOJointRow{\{E\mathbin{\Vert} C_{22}^{'}\}}{(\frac{-n_{x}-\sqrt{3} n_{y}}{2},\frac{-\sqrt{3} n_{x}+n_{y}}{2},-n_{z})}{0}{B}{(0,0,0)}{(0,0,0)}
  \MOOJointRow{\{C_{2\perp}\Theta\mathbin{\Vert} E\}}{(-n_{x},-n_{y},-n_{z})}{0}{-B}{(0,0,0)}{(0,0,0)}
  \MOOJointRow{\{C_{2\perp}\Theta\mathbin{\Vert} C_{3}^{+}\}}{(\frac{n_{x}+\sqrt{3} n_{y}}{2},\frac{-\sqrt{3} n_{x}+n_{y}}{2},-n_{z})}{0}{-B}{(0,0,0)}{(0,0,0)}
  \MOOJointRow{\{C_{2\perp}\Theta\mathbin{\Vert} C_{3}^{-}\}}{(\frac{n_{x}-\sqrt{3} n_{y}}{2},\frac{\sqrt{3} n_{x}+n_{y}}{2},-n_{z})}{0}{-B}{(0,0,0)}{(0,0,0)}
  \MOOJointRow{\{C_{2\perp}\Theta\mathbin{\Vert} C_{23}^{'}\}}{(\frac{n_{x}-\sqrt{3} n_{y}}{2},\frac{-\sqrt{3} n_{x}-n_{y}}{2},n_{z})}{0}{-B}{(0,0,0)}{(0,0,0)}
  \MOOJointRow{\{C_{2\perp}\Theta\mathbin{\Vert} C_{2x}\}}{(-n_{x},n_{y},n_{z})}{0}{-B}{(0,0,0)}{(0,0,0)}
  \MOOJointRow{\{C_{2\perp}\Theta\mathbin{\Vert} C_{22}^{'}\}}{(\frac{n_{x}+\sqrt{3} n_{y}}{2},\frac{\sqrt{3} n_{x}-n_{y}}{2},n_{z})}{0}{-B}{(0,0,0)}{(0,0,0)}
}
\MOOJointEndTable

\MOOJointTable{Wyckoff MOOs and tensorial forms for \mbox{\texttt{162.1.2.3.L}}, \mbox{\texttt{163.1.2.3.L}}, \mbox{\texttt{166.1.2.3.L}}, \mbox{\texttt{167.1.2.3.L}}}{tab:magnetic-orientation-107,tab:magnetic-orientation-117,tab:moo-responses-107,tab:moo-responses-117}
\MOOJointClass{2}{a}{\(G_{a}=\bigl\{\)\(\{E\mathbin{\Vert} E\}\),\allowbreak{} \(\{E\mathbin{\Vert} C_{3}^{+}\}\),\allowbreak{} \(\{E\mathbin{\Vert} C_{3}^{-}\}\),\allowbreak{} \(\{E\mathbin{\Vert} I\}\),\allowbreak{} \(\{E\mathbin{\Vert} S_{6}^{-}\}\),\allowbreak{} \(\{E\mathbin{\Vert} S_{6}^{+}\}\),\allowbreak{} \(\{C_{2\perp}\mathbin{\Vert} C_{23}^{'}\}\),\allowbreak{} \(\{C_{2\perp}\mathbin{\Vert} C_{2x}\}\),\allowbreak{} \(\{C_{2\perp}\mathbin{\Vert} C_{22}^{'}\}\),\allowbreak{} \(\{C_{2\perp}\mathbin{\Vert} \sigma_{d3}\}\),\allowbreak{} \(\{C_{2\perp}\mathbin{\Vert} \sigma_{x}\}\),\allowbreak{} \(\{C_{2\perp}\mathbin{\Vert} \sigma_{d2}\}\)\(\bigr\}\)}{
  \MOOJointRow{\{E\mathbin{\Vert} E\}}{(0,0,1)}{0}{0}{(0,0,0)}{(0,0,0)}
  \MOOJointRow{\{\Theta\mathbin{\Vert} C_{23}^{'}\}}{(0,0,-1)}{0}{0}{(0,0,0)}{(0,0,0)}
}
\MOOJointClass{6}{b}{\(G_{b}=\bigl\{\)\(\{E\mathbin{\Vert} E\}\),\allowbreak{} \(\{E\mathbin{\Vert} I\}\),\allowbreak{} \(\{\Theta\mathbin{\Vert} C_{23}^{'}\}\),\allowbreak{} \(\{\Theta\mathbin{\Vert} \sigma_{d3}\}\)\(\bigr\}\)}{
  \MOOJointRow{\{E\mathbin{\Vert} E\}}{(1,\sqrt{3},0)}{0}{0}{(0,0,0)}{(-\sqrt{3} M_{2},M_{2},M_{1})}
  \MOOJointRow{\{E\mathbin{\Vert} C_{3}^{+}\}}{(-2,0,0)}{0}{0}{(0,0,0)}{(0,-2 M_{2},M_{1})}
  \MOOJointRow{\{E\mathbin{\Vert} C_{3}^{-}\}}{(1,-\sqrt{3},0)}{0}{0}{(0,0,0)}{(\sqrt{3} M_{2},M_{2},M_{1})}
  \MOOJointRow{\{C_{2\perp}\Theta\mathbin{\Vert} E\}}{(-1,-\sqrt{3},0)}{0}{0}{(0,0,0)}{(\sqrt{3} M_{2},-M_{2},-M_{1})}
  \MOOJointRow{\{C_{2\perp}\Theta\mathbin{\Vert} C_{3}^{+}\}}{(2,0,0)}{0}{0}{(0,0,0)}{(0,2 M_{2},-M_{1})}
  \MOOJointRow{\{C_{2\perp}\Theta\mathbin{\Vert} C_{3}^{-}\}}{(-1,\sqrt{3},0)}{0}{0}{(0,0,0)}{(-\sqrt{3} M_{2},-M_{2},-M_{1})}
}
\MOOJointClass{6}{c}{\(G_{c}=\bigl\{\)\(\{E\mathbin{\Vert} E\}\),\allowbreak{} \(\{E\mathbin{\Vert} I\}\),\allowbreak{} \(\{C_{2\perp}\mathbin{\Vert} C_{23}^{'}\}\),\allowbreak{} \(\{C_{2\perp}\mathbin{\Vert} \sigma_{d3}\}\)\(\bigr\}\)}{
  \MOOJointRow{\{E\mathbin{\Vert} E\}}{(\sqrt{3} n_{x},-n_{x},n_{z})}{0}{0}{(0,0,0)}{(\frac{M_{1}}{\sqrt{3}},M_{1},0)}
  \MOOJointRow{\{E\mathbin{\Vert} C_{3}^{+}\}}{(0,2 n_{x},n_{z})}{0}{0}{(0,0,0)}{(\frac{-2 M_{1}}{\sqrt{3}},0,0)}
  \MOOJointRow{\{E\mathbin{\Vert} C_{3}^{-}\}}{(-\sqrt{3} n_{x},-n_{x},n_{z})}{0}{0}{(0,0,0)}{(\frac{M_{1}}{\sqrt{3}},-M_{1},0)}
  \MOOJointRow{\{\Theta\mathbin{\Vert} C_{23}^{'}\}}{(-\sqrt{3} n_{x},n_{x},-n_{z})}{0}{0}{(0,0,0)}{(-\frac{M_{1}}{\sqrt{3}},-M_{1},0)}
  \MOOJointRow{\{\Theta\mathbin{\Vert} C_{2x}\}}{(\sqrt{3} n_{x},n_{x},-n_{z})}{0}{0}{(0,0,0)}{(-\frac{M_{1}}{\sqrt{3}},M_{1},0)}
  \MOOJointRow{\{\Theta\mathbin{\Vert} C_{22}^{'}\}}{(0,-2 n_{x},-n_{z})}{0}{0}{(0,0,0)}{(\frac{2 M_{1}}{\sqrt{3}},0,0)}
}
\MOOJointClass{12}{d}{\(G_{d}=\bigl\{\)\(\{E\mathbin{\Vert} E\}\),\allowbreak{} \(\{E\mathbin{\Vert} I\}\)\(\bigr\}\)}{
  \MOOJointRow{\{E\mathbin{\Vert} E\}}{(n_{x},n_{y},n_{z})}{0}{0}{(0,0,0)}{(M_{3},M_{2},M_{1})}
  \MOOJointRow{\{E\mathbin{\Vert} C_{3}^{+}\}}{(\frac{-n_{x}-\sqrt{3} n_{y}}{2},\frac{\sqrt{3} n_{x}-n_{y}}{2},n_{z})}{0}{0}{(0,0,0)}{(\frac{-\sqrt{3} M_{2}-M_{3}}{2},\frac{-M_{2}+\sqrt{3} M_{3}}{2},M_{1})}
  \MOOJointRow{\{E\mathbin{\Vert} C_{3}^{-}\}}{(\frac{-n_{x}+\sqrt{3} n_{y}}{2},\frac{-\sqrt{3} n_{x}-n_{y}}{2},n_{z})}{0}{0}{(0,0,0)}{(\frac{\sqrt{3} M_{2}-M_{3}}{2},\frac{-M_{2}-\sqrt{3} M_{3}}{2},M_{1})}
  \MOOJointRow{\{\Theta\mathbin{\Vert} C_{23}^{'}\}}{(\frac{-n_{x}+\sqrt{3} n_{y}}{2},\frac{\sqrt{3} n_{x}+n_{y}}{2},-n_{z})}{0}{0}{(0,0,0)}{(\frac{-\sqrt{3} M_{2}+M_{3}}{2},\frac{-M_{2}-\sqrt{3} M_{3}}{2},M_{1})}
  \MOOJointRow{\{\Theta\mathbin{\Vert} C_{2x}\}}{(n_{x},-n_{y},-n_{z})}{0}{0}{(0,0,0)}{(-M_{3},M_{2},M_{1})}
  \MOOJointRow{\{\Theta\mathbin{\Vert} C_{22}^{'}\}}{(\frac{-n_{x}-\sqrt{3} n_{y}}{2},\frac{-\sqrt{3} n_{x}+n_{y}}{2},-n_{z})}{0}{0}{(0,0,0)}{(\frac{\sqrt{3} M_{2}+M_{3}}{2},\frac{-M_{2}+\sqrt{3} M_{3}}{2},M_{1})}
  \MOOJointRow{\{C_{2\perp}\Theta\mathbin{\Vert} E\}}{(-n_{x},-n_{y},-n_{z})}{0}{0}{(0,0,0)}{(-M_{3},-M_{2},-M_{1})}
  \MOOJointRow{\{C_{2\perp}\Theta\mathbin{\Vert} C_{3}^{+}\}}{(\frac{n_{x}+\sqrt{3} n_{y}}{2},\frac{-\sqrt{3} n_{x}+n_{y}}{2},-n_{z})}{0}{0}{(0,0,0)}{(\frac{\sqrt{3} M_{2}+M_{3}}{2},\frac{M_{2}-\sqrt{3} M_{3}}{2},-M_{1})}
  \MOOJointRow{\{C_{2\perp}\Theta\mathbin{\Vert} C_{3}^{-}\}}{(\frac{n_{x}-\sqrt{3} n_{y}}{2},\frac{\sqrt{3} n_{x}+n_{y}}{2},-n_{z})}{0}{0}{(0,0,0)}{(\frac{-\sqrt{3} M_{2}+M_{3}}{2},\frac{M_{2}+\sqrt{3} M_{3}}{2},-M_{1})}
  \MOOJointRow{\{C_{2\perp}\mathbin{\Vert} C_{23}^{'}\}}{(\frac{n_{x}-\sqrt{3} n_{y}}{2},\frac{-\sqrt{3} n_{x}-n_{y}}{2},n_{z})}{0}{0}{(0,0,0)}{(\frac{\sqrt{3} M_{2}-M_{3}}{2},\frac{M_{2}+\sqrt{3} M_{3}}{2},-M_{1})}
  \MOOJointRow{\{C_{2\perp}\mathbin{\Vert} C_{2x}\}}{(-n_{x},n_{y},n_{z})}{0}{0}{(0,0,0)}{(M_{3},-M_{2},-M_{1})}
  \MOOJointRow{\{C_{2\perp}\mathbin{\Vert} C_{22}^{'}\}}{(\frac{n_{x}+\sqrt{3} n_{y}}{2},\frac{\sqrt{3} n_{x}-n_{y}}{2},n_{z})}{0}{0}{(0,0,0)}{(\frac{-\sqrt{3} M_{2}-M_{3}}{2},\frac{M_{2}-\sqrt{3} M_{3}}{2},-M_{1})}
}
\MOOJointEndTable

\MOOJointTable{Wyckoff MOOs and tensorial forms for \mbox{\texttt{162.2.1.1.L}}, \mbox{\texttt{162.2.1.2.L}}, \mbox{\texttt{166.2.1.1.L}}, \mbox{\texttt{166.2.1.2.L}}}{tab:magnetic-orientation-108,tab:magnetic-orientation-118,tab:moo-responses-108,tab:moo-responses-118}
\MOOJointClass{2}{a}{\(G_{a}=\bigl\{\)\(\{E\mathbin{\Vert} E\}\),\allowbreak{} \(\{E\mathbin{\Vert} C_{3}^{+}\}\),\allowbreak{} \(\{E\mathbin{\Vert} C_{3}^{-}\}\),\allowbreak{} \(\{E\mathbin{\Vert} I\}\),\allowbreak{} \(\{E\mathbin{\Vert} S_{6}^{-}\}\),\allowbreak{} \(\{E\mathbin{\Vert} S_{6}^{+}\}\),\allowbreak{} \(\{\Theta\mathbin{\Vert} E\}\),\allowbreak{} \(\{\Theta\mathbin{\Vert} C_{3}^{+}\}\),\allowbreak{} \(\{\Theta\mathbin{\Vert} C_{3}^{-}\}\),\allowbreak{} \(\{\Theta\mathbin{\Vert} I\}\),\allowbreak{} \(\{\Theta\mathbin{\Vert} S_{6}^{-}\}\),\allowbreak{} \(\{\Theta\mathbin{\Vert} S_{6}^{+}\}\),\allowbreak{} \(\{C_{2\perp}\Theta\mathbin{\Vert} C_{23}^{'}\}\),\allowbreak{} \(\{C_{2\perp}\Theta\mathbin{\Vert} C_{2x}\}\),\allowbreak{} \(\{C_{2\perp}\Theta\mathbin{\Vert} C_{22}^{'}\}\),\allowbreak{} \(\{C_{2\perp}\Theta\mathbin{\Vert} \sigma_{d3}\}\),\allowbreak{} \(\{C_{2\perp}\Theta\mathbin{\Vert} \sigma_{x}\}\),\allowbreak{} \(\{C_{2\perp}\Theta\mathbin{\Vert} \sigma_{d2}\}\),\allowbreak{} \(\{C_{2\perp}\mathbin{\Vert} C_{23}^{'}\}\),\allowbreak{} \(\{C_{2\perp}\mathbin{\Vert} C_{2x}\}\),\allowbreak{} \(\{C_{2\perp}\mathbin{\Vert} C_{22}^{'}\}\),\allowbreak{} \(\{C_{2\perp}\mathbin{\Vert} \sigma_{d3}\}\),\allowbreak{} \(\{C_{2\perp}\mathbin{\Vert} \sigma_{x}\}\),\allowbreak{} \(\{C_{2\perp}\mathbin{\Vert} \sigma_{d2}\}\)\(\bigr\}\)}{
  \MOOJointRow{\{E\mathbin{\Vert} E\}}{(0,0,1)}{0}{0}{(0,0,0)}{(0,0,0)}
  \MOOJointRow{\{E\mathbin{\Vert} C_{23}^{'}\}}{(0,0,-1)}{0}{0}{(0,0,0)}{(0,0,0)}
}
\MOOJointClass{6}{b}{\(G_{b}=\bigl\{\)\(\{E\mathbin{\Vert} E\}\),\allowbreak{} \(\{E\mathbin{\Vert} C_{23}^{'}\}\),\allowbreak{} \(\{E\mathbin{\Vert} I\}\),\allowbreak{} \(\{E\mathbin{\Vert} \sigma_{d3}\}\),\allowbreak{} \(\{\Theta\mathbin{\Vert} E\}\),\allowbreak{} \(\{\Theta\mathbin{\Vert} C_{23}^{'}\}\),\allowbreak{} \(\{\Theta\mathbin{\Vert} I\}\),\allowbreak{} \(\{\Theta\mathbin{\Vert} \sigma_{d3}\}\)\(\bigr\}\)}{
  \MOOJointRow{\{E\mathbin{\Vert} E\}}{(1,\sqrt{3},0)}{0}{0}{(0,0,0)}{(0,0,0)}
  \MOOJointRow{\{E\mathbin{\Vert} C_{3}^{+}\}}{(-2,0,0)}{0}{0}{(0,0,0)}{(0,0,0)}
  \MOOJointRow{\{E\mathbin{\Vert} C_{3}^{-}\}}{(1,-\sqrt{3},0)}{0}{0}{(0,0,0)}{(0,0,0)}
  \MOOJointRow{\{C_{2\perp}\Theta\mathbin{\Vert} E\}}{(-1,-\sqrt{3},0)}{0}{0}{(0,0,0)}{(0,0,0)}
  \MOOJointRow{\{C_{2\perp}\Theta\mathbin{\Vert} C_{3}^{+}\}}{(2,0,0)}{0}{0}{(0,0,0)}{(0,0,0)}
  \MOOJointRow{\{C_{2\perp}\Theta\mathbin{\Vert} C_{3}^{-}\}}{(-1,\sqrt{3},0)}{0}{0}{(0,0,0)}{(0,0,0)}
}
\MOOJointClass{6}{c}{\(G_{c}=\bigl\{\)\(\{E\mathbin{\Vert} E\}\),\allowbreak{} \(\{E\mathbin{\Vert} I\}\),\allowbreak{} \(\{\Theta\mathbin{\Vert} E\}\),\allowbreak{} \(\{\Theta\mathbin{\Vert} I\}\),\allowbreak{} \(\{C_{2\perp}\Theta\mathbin{\Vert} C_{23}^{'}\}\),\allowbreak{} \(\{C_{2\perp}\Theta\mathbin{\Vert} \sigma_{d3}\}\),\allowbreak{} \(\{C_{2\perp}\mathbin{\Vert} C_{23}^{'}\}\),\allowbreak{} \(\{C_{2\perp}\mathbin{\Vert} \sigma_{d3}\}\)\(\bigr\}\)}{
  \MOOJointRow{\{E\mathbin{\Vert} E\}}{(\sqrt{3} n_{x},-n_{x},n_{z})}{0}{0}{(0,0,0)}{(0,0,0)}
  \MOOJointRow{\{E\mathbin{\Vert} C_{3}^{+}\}}{(0,2 n_{x},n_{z})}{0}{0}{(0,0,0)}{(0,0,0)}
  \MOOJointRow{\{E\mathbin{\Vert} C_{3}^{-}\}}{(-\sqrt{3} n_{x},-n_{x},n_{z})}{0}{0}{(0,0,0)}{(0,0,0)}
  \MOOJointRow{\{E\mathbin{\Vert} C_{23}^{'}\}}{(-\sqrt{3} n_{x},n_{x},-n_{z})}{0}{0}{(0,0,0)}{(0,0,0)}
  \MOOJointRow{\{E\mathbin{\Vert} C_{2x}\}}{(\sqrt{3} n_{x},n_{x},-n_{z})}{0}{0}{(0,0,0)}{(0,0,0)}
  \MOOJointRow{\{E\mathbin{\Vert} C_{22}^{'}\}}{(0,-2 n_{x},-n_{z})}{0}{0}{(0,0,0)}{(0,0,0)}
}
\MOOJointClass{12}{d}{\(G_{d}=\bigl\{\)\(\{E\mathbin{\Vert} E\}\),\allowbreak{} \(\{E\mathbin{\Vert} I\}\),\allowbreak{} \(\{\Theta\mathbin{\Vert} E\}\),\allowbreak{} \(\{\Theta\mathbin{\Vert} I\}\)\(\bigr\}\)}{
  \MOOJointRow{\{E\mathbin{\Vert} E\}}{(n_{x},n_{y},n_{z})}{0}{0}{(0,0,0)}{(0,0,0)}
  \MOOJointRow{\{E\mathbin{\Vert} C_{3}^{+}\}}{(\frac{-n_{x}-\sqrt{3} n_{y}}{2},\frac{\sqrt{3} n_{x}-n_{y}}{2},n_{z})}{0}{0}{(0,0,0)}{(0,0,0)}
  \MOOJointRow{\{E\mathbin{\Vert} C_{3}^{-}\}}{(\frac{-n_{x}+\sqrt{3} n_{y}}{2},\frac{-\sqrt{3} n_{x}-n_{y}}{2},n_{z})}{0}{0}{(0,0,0)}{(0,0,0)}
  \MOOJointRow{\{E\mathbin{\Vert} C_{23}^{'}\}}{(\frac{-n_{x}+\sqrt{3} n_{y}}{2},\frac{\sqrt{3} n_{x}+n_{y}}{2},-n_{z})}{0}{0}{(0,0,0)}{(0,0,0)}
  \MOOJointRow{\{E\mathbin{\Vert} C_{2x}\}}{(n_{x},-n_{y},-n_{z})}{0}{0}{(0,0,0)}{(0,0,0)}
  \MOOJointRow{\{E\mathbin{\Vert} C_{22}^{'}\}}{(\frac{-n_{x}-\sqrt{3} n_{y}}{2},\frac{-\sqrt{3} n_{x}+n_{y}}{2},-n_{z})}{0}{0}{(0,0,0)}{(0,0,0)}
  \MOOJointRow{\{C_{2\perp}\Theta\mathbin{\Vert} E\}}{(-n_{x},-n_{y},-n_{z})}{0}{0}{(0,0,0)}{(0,0,0)}
  \MOOJointRow{\{C_{2\perp}\Theta\mathbin{\Vert} C_{3}^{+}\}}{(\frac{n_{x}+\sqrt{3} n_{y}}{2},\frac{-\sqrt{3} n_{x}+n_{y}}{2},-n_{z})}{0}{0}{(0,0,0)}{(0,0,0)}
  \MOOJointRow{\{C_{2\perp}\Theta\mathbin{\Vert} C_{3}^{-}\}}{(\frac{n_{x}-\sqrt{3} n_{y}}{2},\frac{\sqrt{3} n_{x}+n_{y}}{2},-n_{z})}{0}{0}{(0,0,0)}{(0,0,0)}
  \MOOJointRow{\{C_{2\perp}\Theta\mathbin{\Vert} C_{23}^{'}\}}{(\frac{n_{x}-\sqrt{3} n_{y}}{2},\frac{-\sqrt{3} n_{x}-n_{y}}{2},n_{z})}{0}{0}{(0,0,0)}{(0,0,0)}
  \MOOJointRow{\{C_{2\perp}\Theta\mathbin{\Vert} C_{2x}\}}{(-n_{x},n_{y},n_{z})}{0}{0}{(0,0,0)}{(0,0,0)}
  \MOOJointRow{\{C_{2\perp}\Theta\mathbin{\Vert} C_{22}^{'}\}}{(\frac{n_{x}+\sqrt{3} n_{y}}{2},\frac{\sqrt{3} n_{x}-n_{y}}{2},n_{z})}{0}{0}{(0,0,0)}{(0,0,0)}
}
\MOOJointEndTable

\MOOJointTable{Wyckoff MOOs and tensorial forms for \mbox{\texttt{164.1.1.1.L}}, \mbox{\texttt{165.1.1.1.L}}}{tab:magnetic-orientation-109,tab:moo-responses-109}
\MOOJointClass{2}{a}{\(G_{a}=\bigl\{\)\(\{E\mathbin{\Vert} E\}\),\allowbreak{} \(\{E\mathbin{\Vert} C_{3}^{+}\}\),\allowbreak{} \(\{E\mathbin{\Vert} C_{3}^{-}\}\),\allowbreak{} \(\{E\mathbin{\Vert} I\}\),\allowbreak{} \(\{E\mathbin{\Vert} S_{6}^{-}\}\),\allowbreak{} \(\{E\mathbin{\Vert} S_{6}^{+}\}\),\allowbreak{} \(\{C_{2\perp}\Theta\mathbin{\Vert} C_{23}^{''}\}\),\allowbreak{} \(\{C_{2\perp}\Theta\mathbin{\Vert} C_{2y}\}\),\allowbreak{} \(\{C_{2\perp}\Theta\mathbin{\Vert} C_{22}^{''}\}\),\allowbreak{} \(\{C_{2\perp}\Theta\mathbin{\Vert} \sigma_{v3}\}\),\allowbreak{} \(\{C_{2\perp}\Theta\mathbin{\Vert} \sigma_{y}\}\),\allowbreak{} \(\{C_{2\perp}\Theta\mathbin{\Vert} \sigma_{v2}\}\)\(\bigr\}\)}{
  \MOOJointRow{\{E\mathbin{\Vert} E\}}{(0,0,1)}{0}{0}{(0,0,0)}{(0,0,M_{1})}
  \MOOJointRow{\{E\mathbin{\Vert} C_{23}^{''}\}}{(0,0,-1)}{0}{0}{(0,0,0)}{(0,0,-M_{1})}
}
\MOOJointClass{6}{b}{\(G_{b}=\bigl\{\)\(\{E\mathbin{\Vert} E\}\),\allowbreak{} \(\{E\mathbin{\Vert} C_{23}^{''}\}\),\allowbreak{} \(\{E\mathbin{\Vert} I\}\),\allowbreak{} \(\{E\mathbin{\Vert} \sigma_{v3}\}\)\(\bigr\}\)}{
  \MOOJointRow{\{E\mathbin{\Vert} E\}}{(\sqrt{3},-1,0)}{0}{0}{(0,0,0)}{(-\sqrt{3} M_{1},M_{1},0)}
  \MOOJointRow{\{E\mathbin{\Vert} C_{3}^{+}\}}{(0,2,0)}{0}{0}{(0,0,0)}{(0,-2 M_{1},0)}
  \MOOJointRow{\{E\mathbin{\Vert} C_{3}^{-}\}}{(-\sqrt{3},-1,0)}{0}{0}{(0,0,0)}{(\sqrt{3} M_{1},M_{1},0)}
  \MOOJointRow{\{C_{2\perp}\Theta\mathbin{\Vert} E\}}{(-\sqrt{3},1,0)}{0}{0}{(0,0,0)}{(\sqrt{3} M_{1},-M_{1},0)}
  \MOOJointRow{\{C_{2\perp}\Theta\mathbin{\Vert} C_{3}^{+}\}}{(0,-2,0)}{0}{0}{(0,0,0)}{(0,2 M_{1},0)}
  \MOOJointRow{\{C_{2\perp}\Theta\mathbin{\Vert} C_{3}^{-}\}}{(\sqrt{3},1,0)}{0}{0}{(0,0,0)}{(-\sqrt{3} M_{1},-M_{1},0)}
}
\MOOJointClass{6}{c}{\(G_{c}=\bigl\{\)\(\{E\mathbin{\Vert} E\}\),\allowbreak{} \(\{E\mathbin{\Vert} I\}\),\allowbreak{} \(\{C_{2\perp}\Theta\mathbin{\Vert} C_{23}^{''}\}\),\allowbreak{} \(\{C_{2\perp}\Theta\mathbin{\Vert} \sigma_{v3}\}\)\(\bigr\}\)}{
  \MOOJointRow{\{E\mathbin{\Vert} E\}}{(n_{x},\sqrt{3} n_{x},n_{z})}{0}{0}{(0,0,0)}{(\frac{M_{2}}{\sqrt{3}},M_{2},M_{1})}
  \MOOJointRow{\{E\mathbin{\Vert} C_{3}^{+}\}}{(-2 n_{x},0,n_{z})}{0}{0}{(0,0,0)}{(\frac{-2 M_{2}}{\sqrt{3}},0,M_{1})}
  \MOOJointRow{\{E\mathbin{\Vert} C_{3}^{-}\}}{(n_{x},-\sqrt{3} n_{x},n_{z})}{0}{0}{(0,0,0)}{(\frac{M_{2}}{\sqrt{3}},-M_{2},M_{1})}
  \MOOJointRow{\{E\mathbin{\Vert} C_{23}^{''}\}}{(-n_{x},-\sqrt{3} n_{x},-n_{z})}{0}{0}{(0,0,0)}{(-\frac{M_{2}}{\sqrt{3}},-M_{2},-M_{1})}
  \MOOJointRow{\{E\mathbin{\Vert} C_{2y}\}}{(-n_{x},\sqrt{3} n_{x},-n_{z})}{0}{0}{(0,0,0)}{(-\frac{M_{2}}{\sqrt{3}},M_{2},-M_{1})}
  \MOOJointRow{\{E\mathbin{\Vert} C_{22}^{''}\}}{(2 n_{x},0,-n_{z})}{0}{0}{(0,0,0)}{(\frac{2 M_{2}}{\sqrt{3}},0,-M_{1})}
}
\MOOJointClass{12}{d}{\(G_{d}=\bigl\{\)\(\{E\mathbin{\Vert} E\}\),\allowbreak{} \(\{E\mathbin{\Vert} I\}\)\(\bigr\}\)}{
  \MOOJointRow{\{E\mathbin{\Vert} E\}}{(n_{x},n_{y},n_{z})}{0}{0}{(0,0,0)}{(M_{3},M_{2},M_{1})}
  \MOOJointRow{\{E\mathbin{\Vert} C_{3}^{+}\}}{(\frac{-n_{x}-\sqrt{3} n_{y}}{2},\frac{\sqrt{3} n_{x}-n_{y}}{2},n_{z})}{0}{0}{(0,0,0)}{(\frac{-\sqrt{3} M_{2}-M_{3}}{2},\frac{-M_{2}+\sqrt{3} M_{3}}{2},M_{1})}
  \MOOJointRow{\{E\mathbin{\Vert} C_{3}^{-}\}}{(\frac{-n_{x}+\sqrt{3} n_{y}}{2},\frac{-\sqrt{3} n_{x}-n_{y}}{2},n_{z})}{0}{0}{(0,0,0)}{(\frac{\sqrt{3} M_{2}-M_{3}}{2},\frac{-M_{2}-\sqrt{3} M_{3}}{2},M_{1})}
  \MOOJointRow{\{E\mathbin{\Vert} C_{23}^{''}\}}{(\frac{n_{x}-\sqrt{3} n_{y}}{2},\frac{-\sqrt{3} n_{x}-n_{y}}{2},-n_{z})}{0}{0}{(0,0,0)}{(\frac{-\sqrt{3} M_{2}+M_{3}}{2},\frac{-M_{2}-\sqrt{3} M_{3}}{2},-M_{1})}
  \MOOJointRow{\{E\mathbin{\Vert} C_{2y}\}}{(-n_{x},n_{y},-n_{z})}{0}{0}{(0,0,0)}{(-M_{3},M_{2},-M_{1})}
  \MOOJointRow{\{E\mathbin{\Vert} C_{22}^{''}\}}{(\frac{n_{x}+\sqrt{3} n_{y}}{2},\frac{\sqrt{3} n_{x}-n_{y}}{2},-n_{z})}{0}{0}{(0,0,0)}{(\frac{\sqrt{3} M_{2}+M_{3}}{2},\frac{-M_{2}+\sqrt{3} M_{3}}{2},-M_{1})}
  \MOOJointRow{\{C_{2\perp}\Theta\mathbin{\Vert} E\}}{(-n_{x},-n_{y},-n_{z})}{0}{0}{(0,0,0)}{(-M_{3},-M_{2},-M_{1})}
  \MOOJointRow{\{C_{2\perp}\Theta\mathbin{\Vert} C_{3}^{+}\}}{(\frac{n_{x}+\sqrt{3} n_{y}}{2},\frac{-\sqrt{3} n_{x}+n_{y}}{2},-n_{z})}{0}{0}{(0,0,0)}{(\frac{\sqrt{3} M_{2}+M_{3}}{2},\frac{M_{2}-\sqrt{3} M_{3}}{2},-M_{1})}
  \MOOJointRow{\{C_{2\perp}\Theta\mathbin{\Vert} C_{3}^{-}\}}{(\frac{n_{x}-\sqrt{3} n_{y}}{2},\frac{\sqrt{3} n_{x}+n_{y}}{2},-n_{z})}{0}{0}{(0,0,0)}{(\frac{-\sqrt{3} M_{2}+M_{3}}{2},\frac{M_{2}+\sqrt{3} M_{3}}{2},-M_{1})}
  \MOOJointRow{\{C_{2\perp}\Theta\mathbin{\Vert} C_{23}^{''}\}}{(\frac{-n_{x}+\sqrt{3} n_{y}}{2},\frac{\sqrt{3} n_{x}+n_{y}}{2},n_{z})}{0}{0}{(0,0,0)}{(\frac{\sqrt{3} M_{2}-M_{3}}{2},\frac{M_{2}+\sqrt{3} M_{3}}{2},M_{1})}
  \MOOJointRow{\{C_{2\perp}\Theta\mathbin{\Vert} C_{2y}\}}{(n_{x},-n_{y},n_{z})}{0}{0}{(0,0,0)}{(M_{3},-M_{2},M_{1})}
  \MOOJointRow{\{C_{2\perp}\Theta\mathbin{\Vert} C_{22}^{''}\}}{(\frac{-n_{x}-\sqrt{3} n_{y}}{2},\frac{-\sqrt{3} n_{x}+n_{y}}{2},n_{z})}{0}{0}{(0,0,0)}{(\frac{-\sqrt{3} M_{2}-M_{3}}{2},\frac{M_{2}-\sqrt{3} M_{3}}{2},M_{1})}
}
\MOOJointEndTable

\MOOJointTable{Wyckoff MOOs and tensorial forms for \mbox{\texttt{164.1.2.1.L}}, \mbox{\texttt{165.1.2.1.L}}}{tab:magnetic-orientation-110,tab:moo-responses-110}
\MOOJointClass{2}{a}{\(G_{a}=\bigl\{\)\(\{E\mathbin{\Vert} E\}\),\allowbreak{} \(\{E\mathbin{\Vert} C_{3}^{+}\}\),\allowbreak{} \(\{E\mathbin{\Vert} C_{3}^{-}\}\),\allowbreak{} \(\{\Theta\mathbin{\Vert} I\}\),\allowbreak{} \(\{\Theta\mathbin{\Vert} S_{6}^{-}\}\),\allowbreak{} \(\{\Theta\mathbin{\Vert} S_{6}^{+}\}\),\allowbreak{} \(\{C_{2\perp}\Theta\mathbin{\Vert} \sigma_{v3}\}\),\allowbreak{} \(\{C_{2\perp}\Theta\mathbin{\Vert} \sigma_{y}\}\),\allowbreak{} \(\{C_{2\perp}\Theta\mathbin{\Vert} \sigma_{v2}\}\),\allowbreak{} \(\{C_{2\perp}\mathbin{\Vert} C_{23}^{''}\}\),\allowbreak{} \(\{C_{2\perp}\mathbin{\Vert} C_{2y}\}\),\allowbreak{} \(\{C_{2\perp}\mathbin{\Vert} C_{22}^{''}\}\)\(\bigr\}\)}{
  \MOOJointRow{\{E\mathbin{\Vert} E\}}{(0,0,1)}{0}{B}{(0,0,0)}{(0,0,0)}
  \MOOJointRow{\{E\mathbin{\Vert} \sigma_{v3}\}}{(0,0,-1)}{0}{-B}{(0,0,0)}{(0,0,0)}
}
\MOOJointClass{6}{b}{\(G_{b}=\bigl\{\)\(\{E\mathbin{\Vert} E\}\),\allowbreak{} \(\{E\mathbin{\Vert} \sigma_{v3}\}\),\allowbreak{} \(\{\Theta\mathbin{\Vert} C_{23}^{''}\}\),\allowbreak{} \(\{\Theta\mathbin{\Vert} I\}\)\(\bigr\}\)}{
  \MOOJointRow{\{E\mathbin{\Vert} E\}}{(\sqrt{3},-1,0)}{0}{0}{(0,0,0)}{(0,0,0)}
  \MOOJointRow{\{E\mathbin{\Vert} C_{3}^{+}\}}{(0,2,0)}{0}{0}{(0,0,0)}{(0,0,0)}
  \MOOJointRow{\{E\mathbin{\Vert} C_{3}^{-}\}}{(-\sqrt{3},-1,0)}{0}{0}{(0,0,0)}{(0,0,0)}
  \MOOJointRow{\{C_{2\perp}\Theta\mathbin{\Vert} E\}}{(-\sqrt{3},1,0)}{0}{0}{(0,0,0)}{(0,0,0)}
  \MOOJointRow{\{C_{2\perp}\Theta\mathbin{\Vert} C_{3}^{+}\}}{(0,-2,0)}{0}{0}{(0,0,0)}{(0,0,0)}
  \MOOJointRow{\{C_{2\perp}\Theta\mathbin{\Vert} C_{3}^{-}\}}{(\sqrt{3},1,0)}{0}{0}{(0,0,0)}{(0,0,0)}
}
\MOOJointClass{6}{c}{\(G_{c}=\bigl\{\)\(\{E\mathbin{\Vert} E\}\),\allowbreak{} \(\{\Theta\mathbin{\Vert} I\}\),\allowbreak{} \(\{C_{2\perp}\Theta\mathbin{\Vert} \sigma_{v3}\}\),\allowbreak{} \(\{C_{2\perp}\mathbin{\Vert} C_{23}^{''}\}\)\(\bigr\}\)}{
  \MOOJointRow{\{E\mathbin{\Vert} E\}}{(n_{x},\sqrt{3} n_{x},n_{z})}{0}{B}{(0,0,0)}{(0,0,0)}
  \MOOJointRow{\{E\mathbin{\Vert} C_{3}^{+}\}}{(-2 n_{x},0,n_{z})}{0}{B}{(0,0,0)}{(0,0,0)}
  \MOOJointRow{\{E\mathbin{\Vert} C_{3}^{-}\}}{(n_{x},-\sqrt{3} n_{x},n_{z})}{0}{B}{(0,0,0)}{(0,0,0)}
  \MOOJointRow{\{E\mathbin{\Vert} \sigma_{v3}\}}{(-n_{x},-\sqrt{3} n_{x},-n_{z})}{0}{-B}{(0,0,0)}{(0,0,0)}
  \MOOJointRow{\{E\mathbin{\Vert} \sigma_{y}\}}{(-n_{x},\sqrt{3} n_{x},-n_{z})}{0}{-B}{(0,0,0)}{(0,0,0)}
  \MOOJointRow{\{E\mathbin{\Vert} \sigma_{v2}\}}{(2 n_{x},0,-n_{z})}{0}{-B}{(0,0,0)}{(0,0,0)}
}
\MOOJointClass{12}{d}{\(G_{d}=\bigl\{\)\(\{E\mathbin{\Vert} E\}\),\allowbreak{} \(\{\Theta\mathbin{\Vert} I\}\)\(\bigr\}\)}{
  \MOOJointRow{\{E\mathbin{\Vert} E\}}{(n_{x},n_{y},n_{z})}{0}{B}{(0,0,0)}{(0,0,0)}
  \MOOJointRow{\{E\mathbin{\Vert} C_{3}^{+}\}}{(\frac{-n_{x}-\sqrt{3} n_{y}}{2},\frac{\sqrt{3} n_{x}-n_{y}}{2},n_{z})}{0}{B}{(0,0,0)}{(0,0,0)}
  \MOOJointRow{\{E\mathbin{\Vert} C_{3}^{-}\}}{(\frac{-n_{x}+\sqrt{3} n_{y}}{2},\frac{-\sqrt{3} n_{x}-n_{y}}{2},n_{z})}{0}{B}{(0,0,0)}{(0,0,0)}
  \MOOJointRow{\{E\mathbin{\Vert} \sigma_{v3}\}}{(\frac{n_{x}-\sqrt{3} n_{y}}{2},\frac{-\sqrt{3} n_{x}-n_{y}}{2},-n_{z})}{0}{-B}{(0,0,0)}{(0,0,0)}
  \MOOJointRow{\{E\mathbin{\Vert} \sigma_{y}\}}{(-n_{x},n_{y},-n_{z})}{0}{-B}{(0,0,0)}{(0,0,0)}
  \MOOJointRow{\{E\mathbin{\Vert} \sigma_{v2}\}}{(\frac{n_{x}+\sqrt{3} n_{y}}{2},\frac{\sqrt{3} n_{x}-n_{y}}{2},-n_{z})}{0}{-B}{(0,0,0)}{(0,0,0)}
  \MOOJointRow{\{C_{2\perp}\Theta\mathbin{\Vert} E\}}{(-n_{x},-n_{y},-n_{z})}{0}{-B}{(0,0,0)}{(0,0,0)}
  \MOOJointRow{\{C_{2\perp}\Theta\mathbin{\Vert} C_{3}^{+}\}}{(\frac{n_{x}+\sqrt{3} n_{y}}{2},\frac{-\sqrt{3} n_{x}+n_{y}}{2},-n_{z})}{0}{-B}{(0,0,0)}{(0,0,0)}
  \MOOJointRow{\{C_{2\perp}\Theta\mathbin{\Vert} C_{3}^{-}\}}{(\frac{n_{x}-\sqrt{3} n_{y}}{2},\frac{\sqrt{3} n_{x}+n_{y}}{2},-n_{z})}{0}{-B}{(0,0,0)}{(0,0,0)}
  \MOOJointRow{\{C_{2\perp}\Theta\mathbin{\Vert} \sigma_{v3}\}}{(\frac{-n_{x}+\sqrt{3} n_{y}}{2},\frac{\sqrt{3} n_{x}+n_{y}}{2},n_{z})}{0}{B}{(0,0,0)}{(0,0,0)}
  \MOOJointRow{\{C_{2\perp}\Theta\mathbin{\Vert} \sigma_{y}\}}{(n_{x},-n_{y},n_{z})}{0}{B}{(0,0,0)}{(0,0,0)}
  \MOOJointRow{\{C_{2\perp}\Theta\mathbin{\Vert} \sigma_{v2}\}}{(\frac{-n_{x}-\sqrt{3} n_{y}}{2},\frac{-\sqrt{3} n_{x}+n_{y}}{2},n_{z})}{0}{B}{(0,0,0)}{(0,0,0)}
}
\MOOJointEndTable

\MOOJointTable{Wyckoff MOOs and tensorial forms for \mbox{\texttt{164.1.2.2.L}}, \mbox{\texttt{165.1.2.2.L}}}{tab:magnetic-orientation-111,tab:moo-responses-111}
\MOOJointClass{2}{a}{\(G_{a}=\bigl\{\)\(\{E\mathbin{\Vert} E\}\),\allowbreak{} \(\{E\mathbin{\Vert} C_{3}^{+}\}\),\allowbreak{} \(\{E\mathbin{\Vert} C_{3}^{-}\}\),\allowbreak{} \(\{\Theta\mathbin{\Vert} I\}\),\allowbreak{} \(\{\Theta\mathbin{\Vert} S_{6}^{-}\}\),\allowbreak{} \(\{\Theta\mathbin{\Vert} S_{6}^{+}\}\),\allowbreak{} \(\{C_{2\perp}\Theta\mathbin{\Vert} C_{23}^{''}\}\),\allowbreak{} \(\{C_{2\perp}\Theta\mathbin{\Vert} C_{2y}\}\),\allowbreak{} \(\{C_{2\perp}\Theta\mathbin{\Vert} C_{22}^{''}\}\),\allowbreak{} \(\{C_{2\perp}\mathbin{\Vert} \sigma_{v3}\}\),\allowbreak{} \(\{C_{2\perp}\mathbin{\Vert} \sigma_{y}\}\),\allowbreak{} \(\{C_{2\perp}\mathbin{\Vert} \sigma_{v2}\}\)\(\bigr\}\)}{
  \MOOJointRow{\{E\mathbin{\Vert} E\}}{(0,0,1)}{0}{0}{(0,0,0)}{(0,0,0)}
  \MOOJointRow{\{E\mathbin{\Vert} C_{23}^{''}\}}{(0,0,-1)}{0}{0}{(0,0,0)}{(0,0,0)}
}
\MOOJointClass{6}{b}{\(G_{b}=\bigl\{\)\(\{E\mathbin{\Vert} E\}\),\allowbreak{} \(\{E\mathbin{\Vert} C_{23}^{''}\}\),\allowbreak{} \(\{\Theta\mathbin{\Vert} I\}\),\allowbreak{} \(\{\Theta\mathbin{\Vert} \sigma_{v3}\}\)\(\bigr\}\)}{
  \MOOJointRow{\{E\mathbin{\Vert} E\}}{(\sqrt{3},-1,0)}{0}{B}{(0,0,0)}{(0,0,0)}
  \MOOJointRow{\{E\mathbin{\Vert} C_{3}^{+}\}}{(0,2,0)}{0}{B}{(0,0,0)}{(0,0,0)}
  \MOOJointRow{\{E\mathbin{\Vert} C_{3}^{-}\}}{(-\sqrt{3},-1,0)}{0}{B}{(0,0,0)}{(0,0,0)}
  \MOOJointRow{\{C_{2\perp}\Theta\mathbin{\Vert} E\}}{(-\sqrt{3},1,0)}{0}{-B}{(0,0,0)}{(0,0,0)}
  \MOOJointRow{\{C_{2\perp}\Theta\mathbin{\Vert} C_{3}^{+}\}}{(0,-2,0)}{0}{-B}{(0,0,0)}{(0,0,0)}
  \MOOJointRow{\{C_{2\perp}\Theta\mathbin{\Vert} C_{3}^{-}\}}{(\sqrt{3},1,0)}{0}{-B}{(0,0,0)}{(0,0,0)}
}
\MOOJointClass{6}{c}{\(G_{c}=\bigl\{\)\(\{E\mathbin{\Vert} E\}\),\allowbreak{} \(\{\Theta\mathbin{\Vert} I\}\),\allowbreak{} \(\{C_{2\perp}\Theta\mathbin{\Vert} C_{23}^{''}\}\),\allowbreak{} \(\{C_{2\perp}\mathbin{\Vert} \sigma_{v3}\}\)\(\bigr\}\)}{
  \MOOJointRow{\{E\mathbin{\Vert} E\}}{(n_{x},\sqrt{3} n_{x},n_{z})}{0}{0}{(0,0,0)}{(0,0,0)}
  \MOOJointRow{\{E\mathbin{\Vert} C_{3}^{+}\}}{(-2 n_{x},0,n_{z})}{0}{0}{(0,0,0)}{(0,0,0)}
  \MOOJointRow{\{E\mathbin{\Vert} C_{3}^{-}\}}{(n_{x},-\sqrt{3} n_{x},n_{z})}{0}{0}{(0,0,0)}{(0,0,0)}
  \MOOJointRow{\{E\mathbin{\Vert} C_{23}^{''}\}}{(-n_{x},-\sqrt{3} n_{x},-n_{z})}{0}{0}{(0,0,0)}{(0,0,0)}
  \MOOJointRow{\{E\mathbin{\Vert} C_{2y}\}}{(-n_{x},\sqrt{3} n_{x},-n_{z})}{0}{0}{(0,0,0)}{(0,0,0)}
  \MOOJointRow{\{E\mathbin{\Vert} C_{22}^{''}\}}{(2 n_{x},0,-n_{z})}{0}{0}{(0,0,0)}{(0,0,0)}
}
\MOOJointClass{12}{d}{\(G_{d}=\bigl\{\)\(\{E\mathbin{\Vert} E\}\),\allowbreak{} \(\{\Theta\mathbin{\Vert} I\}\)\(\bigr\}\)}{
  \MOOJointRow{\{E\mathbin{\Vert} E\}}{(n_{x},n_{y},n_{z})}{0}{B}{(0,0,0)}{(0,0,0)}
  \MOOJointRow{\{E\mathbin{\Vert} C_{3}^{+}\}}{(\frac{-n_{x}-\sqrt{3} n_{y}}{2},\frac{\sqrt{3} n_{x}-n_{y}}{2},n_{z})}{0}{B}{(0,0,0)}{(0,0,0)}
  \MOOJointRow{\{E\mathbin{\Vert} C_{3}^{-}\}}{(\frac{-n_{x}+\sqrt{3} n_{y}}{2},\frac{-\sqrt{3} n_{x}-n_{y}}{2},n_{z})}{0}{B}{(0,0,0)}{(0,0,0)}
  \MOOJointRow{\{E\mathbin{\Vert} C_{23}^{''}\}}{(\frac{n_{x}-\sqrt{3} n_{y}}{2},\frac{-\sqrt{3} n_{x}-n_{y}}{2},-n_{z})}{0}{B}{(0,0,0)}{(0,0,0)}
  \MOOJointRow{\{E\mathbin{\Vert} C_{2y}\}}{(-n_{x},n_{y},-n_{z})}{0}{B}{(0,0,0)}{(0,0,0)}
  \MOOJointRow{\{E\mathbin{\Vert} C_{22}^{''}\}}{(\frac{n_{x}+\sqrt{3} n_{y}}{2},\frac{\sqrt{3} n_{x}-n_{y}}{2},-n_{z})}{0}{B}{(0,0,0)}{(0,0,0)}
  \MOOJointRow{\{C_{2\perp}\Theta\mathbin{\Vert} E\}}{(-n_{x},-n_{y},-n_{z})}{0}{-B}{(0,0,0)}{(0,0,0)}
  \MOOJointRow{\{C_{2\perp}\Theta\mathbin{\Vert} C_{3}^{+}\}}{(\frac{n_{x}+\sqrt{3} n_{y}}{2},\frac{-\sqrt{3} n_{x}+n_{y}}{2},-n_{z})}{0}{-B}{(0,0,0)}{(0,0,0)}
  \MOOJointRow{\{C_{2\perp}\Theta\mathbin{\Vert} C_{3}^{-}\}}{(\frac{n_{x}-\sqrt{3} n_{y}}{2},\frac{\sqrt{3} n_{x}+n_{y}}{2},-n_{z})}{0}{-B}{(0,0,0)}{(0,0,0)}
  \MOOJointRow{\{C_{2\perp}\Theta\mathbin{\Vert} C_{23}^{''}\}}{(\frac{-n_{x}+\sqrt{3} n_{y}}{2},\frac{\sqrt{3} n_{x}+n_{y}}{2},n_{z})}{0}{-B}{(0,0,0)}{(0,0,0)}
  \MOOJointRow{\{C_{2\perp}\Theta\mathbin{\Vert} C_{2y}\}}{(n_{x},-n_{y},n_{z})}{0}{-B}{(0,0,0)}{(0,0,0)}
  \MOOJointRow{\{C_{2\perp}\Theta\mathbin{\Vert} C_{22}^{''}\}}{(\frac{-n_{x}-\sqrt{3} n_{y}}{2},\frac{-\sqrt{3} n_{x}+n_{y}}{2},n_{z})}{0}{-B}{(0,0,0)}{(0,0,0)}
}
\MOOJointEndTable

\MOOJointTable{Wyckoff MOOs and tensorial forms for \mbox{\texttt{164.1.2.3.L}}, \mbox{\texttt{165.1.2.3.L}}}{tab:magnetic-orientation-112,tab:moo-responses-112}
\MOOJointClass{2}{a}{\(G_{a}=\bigl\{\)\(\{E\mathbin{\Vert} E\}\),\allowbreak{} \(\{E\mathbin{\Vert} C_{3}^{+}\}\),\allowbreak{} \(\{E\mathbin{\Vert} C_{3}^{-}\}\),\allowbreak{} \(\{E\mathbin{\Vert} I\}\),\allowbreak{} \(\{E\mathbin{\Vert} S_{6}^{-}\}\),\allowbreak{} \(\{E\mathbin{\Vert} S_{6}^{+}\}\),\allowbreak{} \(\{C_{2\perp}\mathbin{\Vert} C_{23}^{''}\}\),\allowbreak{} \(\{C_{2\perp}\mathbin{\Vert} C_{2y}\}\),\allowbreak{} \(\{C_{2\perp}\mathbin{\Vert} C_{22}^{''}\}\),\allowbreak{} \(\{C_{2\perp}\mathbin{\Vert} \sigma_{v3}\}\),\allowbreak{} \(\{C_{2\perp}\mathbin{\Vert} \sigma_{y}\}\),\allowbreak{} \(\{C_{2\perp}\mathbin{\Vert} \sigma_{v2}\}\)\(\bigr\}\)}{
  \MOOJointRow{\{E\mathbin{\Vert} E\}}{(0,0,1)}{0}{0}{(0,0,0)}{(0,0,0)}
  \MOOJointRow{\{\Theta\mathbin{\Vert} C_{23}^{''}\}}{(0,0,-1)}{0}{0}{(0,0,0)}{(0,0,0)}
}
\MOOJointClass{6}{b}{\(G_{b}=\bigl\{\)\(\{E\mathbin{\Vert} E\}\),\allowbreak{} \(\{E\mathbin{\Vert} I\}\),\allowbreak{} \(\{\Theta\mathbin{\Vert} C_{23}^{''}\}\),\allowbreak{} \(\{\Theta\mathbin{\Vert} \sigma_{v3}\}\)\(\bigr\}\)}{
  \MOOJointRow{\{E\mathbin{\Vert} E\}}{(\sqrt{3},-1,0)}{0}{0}{(0,0,0)}{(\frac{M_{2}}{\sqrt{3}},M_{2},M_{1})}
  \MOOJointRow{\{E\mathbin{\Vert} C_{3}^{+}\}}{(0,2,0)}{0}{0}{(0,0,0)}{(\frac{-2 M_{2}}{\sqrt{3}},0,M_{1})}
  \MOOJointRow{\{E\mathbin{\Vert} C_{3}^{-}\}}{(-\sqrt{3},-1,0)}{0}{0}{(0,0,0)}{(\frac{M_{2}}{\sqrt{3}},-M_{2},M_{1})}
  \MOOJointRow{\{C_{2\perp}\Theta\mathbin{\Vert} E\}}{(-\sqrt{3},1,0)}{0}{0}{(0,0,0)}{(-\frac{M_{2}}{\sqrt{3}},-M_{2},-M_{1})}
  \MOOJointRow{\{C_{2\perp}\Theta\mathbin{\Vert} C_{3}^{+}\}}{(0,-2,0)}{0}{0}{(0,0,0)}{(\frac{2 M_{2}}{\sqrt{3}},0,-M_{1})}
  \MOOJointRow{\{C_{2\perp}\Theta\mathbin{\Vert} C_{3}^{-}\}}{(\sqrt{3},1,0)}{0}{0}{(0,0,0)}{(-\frac{M_{2}}{\sqrt{3}},M_{2},-M_{1})}
}
\MOOJointClass{6}{c}{\(G_{c}=\bigl\{\)\(\{E\mathbin{\Vert} E\}\),\allowbreak{} \(\{E\mathbin{\Vert} I\}\),\allowbreak{} \(\{C_{2\perp}\mathbin{\Vert} C_{23}^{''}\}\),\allowbreak{} \(\{C_{2\perp}\mathbin{\Vert} \sigma_{v3}\}\)\(\bigr\}\)}{
  \MOOJointRow{\{E\mathbin{\Vert} E\}}{(n_{x},\sqrt{3} n_{x},n_{z})}{0}{0}{(0,0,0)}{(-\sqrt{3} M_{1},M_{1},0)}
  \MOOJointRow{\{E\mathbin{\Vert} C_{3}^{+}\}}{(-2 n_{x},0,n_{z})}{0}{0}{(0,0,0)}{(0,-2 M_{1},0)}
  \MOOJointRow{\{E\mathbin{\Vert} C_{3}^{-}\}}{(n_{x},-\sqrt{3} n_{x},n_{z})}{0}{0}{(0,0,0)}{(\sqrt{3} M_{1},M_{1},0)}
  \MOOJointRow{\{\Theta\mathbin{\Vert} C_{23}^{''}\}}{(-n_{x},-\sqrt{3} n_{x},-n_{z})}{0}{0}{(0,0,0)}{(\sqrt{3} M_{1},-M_{1},0)}
  \MOOJointRow{\{\Theta\mathbin{\Vert} C_{2y}\}}{(-n_{x},\sqrt{3} n_{x},-n_{z})}{0}{0}{(0,0,0)}{(-\sqrt{3} M_{1},-M_{1},0)}
  \MOOJointRow{\{\Theta\mathbin{\Vert} C_{22}^{''}\}}{(2 n_{x},0,-n_{z})}{0}{0}{(0,0,0)}{(0,2 M_{1},0)}
}
\MOOJointClass{12}{d}{\(G_{d}=\bigl\{\)\(\{E\mathbin{\Vert} E\}\),\allowbreak{} \(\{E\mathbin{\Vert} I\}\)\(\bigr\}\)}{
  \MOOJointRow{\{E\mathbin{\Vert} E\}}{(n_{x},n_{y},n_{z})}{0}{0}{(0,0,0)}{(M_{3},M_{2},M_{1})}
  \MOOJointRow{\{E\mathbin{\Vert} C_{3}^{+}\}}{(\frac{-n_{x}-\sqrt{3} n_{y}}{2},\frac{\sqrt{3} n_{x}-n_{y}}{2},n_{z})}{0}{0}{(0,0,0)}{(\frac{-\sqrt{3} M_{2}-M_{3}}{2},\frac{-M_{2}+\sqrt{3} M_{3}}{2},M_{1})}
  \MOOJointRow{\{E\mathbin{\Vert} C_{3}^{-}\}}{(\frac{-n_{x}+\sqrt{3} n_{y}}{2},\frac{-\sqrt{3} n_{x}-n_{y}}{2},n_{z})}{0}{0}{(0,0,0)}{(\frac{\sqrt{3} M_{2}-M_{3}}{2},\frac{-M_{2}-\sqrt{3} M_{3}}{2},M_{1})}
  \MOOJointRow{\{\Theta\mathbin{\Vert} C_{23}^{''}\}}{(\frac{n_{x}-\sqrt{3} n_{y}}{2},\frac{-\sqrt{3} n_{x}-n_{y}}{2},-n_{z})}{0}{0}{(0,0,0)}{(\frac{\sqrt{3} M_{2}-M_{3}}{2},\frac{M_{2}+\sqrt{3} M_{3}}{2},M_{1})}
  \MOOJointRow{\{\Theta\mathbin{\Vert} C_{2y}\}}{(-n_{x},n_{y},-n_{z})}{0}{0}{(0,0,0)}{(M_{3},-M_{2},M_{1})}
  \MOOJointRow{\{\Theta\mathbin{\Vert} C_{22}^{''}\}}{(\frac{n_{x}+\sqrt{3} n_{y}}{2},\frac{\sqrt{3} n_{x}-n_{y}}{2},-n_{z})}{0}{0}{(0,0,0)}{(\frac{-\sqrt{3} M_{2}-M_{3}}{2},\frac{M_{2}-\sqrt{3} M_{3}}{2},M_{1})}
  \MOOJointRow{\{C_{2\perp}\Theta\mathbin{\Vert} E\}}{(-n_{x},-n_{y},-n_{z})}{0}{0}{(0,0,0)}{(-M_{3},-M_{2},-M_{1})}
  \MOOJointRow{\{C_{2\perp}\Theta\mathbin{\Vert} C_{3}^{+}\}}{(\frac{n_{x}+\sqrt{3} n_{y}}{2},\frac{-\sqrt{3} n_{x}+n_{y}}{2},-n_{z})}{0}{0}{(0,0,0)}{(\frac{\sqrt{3} M_{2}+M_{3}}{2},\frac{M_{2}-\sqrt{3} M_{3}}{2},-M_{1})}
  \MOOJointRow{\{C_{2\perp}\Theta\mathbin{\Vert} C_{3}^{-}\}}{(\frac{n_{x}-\sqrt{3} n_{y}}{2},\frac{\sqrt{3} n_{x}+n_{y}}{2},-n_{z})}{0}{0}{(0,0,0)}{(\frac{-\sqrt{3} M_{2}+M_{3}}{2},\frac{M_{2}+\sqrt{3} M_{3}}{2},-M_{1})}
  \MOOJointRow{\{C_{2\perp}\mathbin{\Vert} C_{23}^{''}\}}{(\frac{-n_{x}+\sqrt{3} n_{y}}{2},\frac{\sqrt{3} n_{x}+n_{y}}{2},n_{z})}{0}{0}{(0,0,0)}{(\frac{-\sqrt{3} M_{2}+M_{3}}{2},\frac{-M_{2}-\sqrt{3} M_{3}}{2},-M_{1})}
  \MOOJointRow{\{C_{2\perp}\mathbin{\Vert} C_{2y}\}}{(n_{x},-n_{y},n_{z})}{0}{0}{(0,0,0)}{(-M_{3},M_{2},-M_{1})}
  \MOOJointRow{\{C_{2\perp}\mathbin{\Vert} C_{22}^{''}\}}{(\frac{-n_{x}-\sqrt{3} n_{y}}{2},\frac{-\sqrt{3} n_{x}+n_{y}}{2},n_{z})}{0}{0}{(0,0,0)}{(\frac{\sqrt{3} M_{2}+M_{3}}{2},\frac{-M_{2}+\sqrt{3} M_{3}}{2},-M_{1})}
}
\MOOJointEndTable

\MOOJointTable{Wyckoff MOOs and tensorial forms for \mbox{\texttt{164.2.1.1.L}}, \mbox{\texttt{164.2.1.2.L}}}{tab:magnetic-orientation-113,tab:moo-responses-113}
\MOOJointClass{2}{a}{\(G_{a}=\bigl\{\)\(\{E\mathbin{\Vert} E\}\),\allowbreak{} \(\{E\mathbin{\Vert} C_{3}^{+}\}\),\allowbreak{} \(\{E\mathbin{\Vert} C_{3}^{-}\}\),\allowbreak{} \(\{E\mathbin{\Vert} I\}\),\allowbreak{} \(\{E\mathbin{\Vert} S_{6}^{-}\}\),\allowbreak{} \(\{E\mathbin{\Vert} S_{6}^{+}\}\),\allowbreak{} \(\{\Theta\mathbin{\Vert} E\}\),\allowbreak{} \(\{\Theta\mathbin{\Vert} C_{3}^{+}\}\),\allowbreak{} \(\{\Theta\mathbin{\Vert} C_{3}^{-}\}\),\allowbreak{} \(\{\Theta\mathbin{\Vert} I\}\),\allowbreak{} \(\{\Theta\mathbin{\Vert} S_{6}^{-}\}\),\allowbreak{} \(\{\Theta\mathbin{\Vert} S_{6}^{+}\}\),\allowbreak{} \(\{C_{2\perp}\Theta\mathbin{\Vert} C_{23}^{''}\}\),\allowbreak{} \(\{C_{2\perp}\Theta\mathbin{\Vert} C_{2y}\}\),\allowbreak{} \(\{C_{2\perp}\Theta\mathbin{\Vert} C_{22}^{''}\}\),\allowbreak{} \(\{C_{2\perp}\Theta\mathbin{\Vert} \sigma_{v3}\}\),\allowbreak{} \(\{C_{2\perp}\Theta\mathbin{\Vert} \sigma_{y}\}\),\allowbreak{} \(\{C_{2\perp}\Theta\mathbin{\Vert} \sigma_{v2}\}\),\allowbreak{} \(\{C_{2\perp}\mathbin{\Vert} C_{23}^{''}\}\),\allowbreak{} \(\{C_{2\perp}\mathbin{\Vert} C_{2y}\}\),\allowbreak{} \(\{C_{2\perp}\mathbin{\Vert} C_{22}^{''}\}\),\allowbreak{} \(\{C_{2\perp}\mathbin{\Vert} \sigma_{v3}\}\),\allowbreak{} \(\{C_{2\perp}\mathbin{\Vert} \sigma_{y}\}\),\allowbreak{} \(\{C_{2\perp}\mathbin{\Vert} \sigma_{v2}\}\)\(\bigr\}\)}{
  \MOOJointRow{\{E\mathbin{\Vert} E\}}{(0,0,1)}{0}{0}{(0,0,0)}{(0,0,0)}
  \MOOJointRow{\{E\mathbin{\Vert} C_{23}^{''}\}}{(0,0,-1)}{0}{0}{(0,0,0)}{(0,0,0)}
}
\MOOJointClass{6}{b}{\(G_{b}=\bigl\{\)\(\{E\mathbin{\Vert} E\}\),\allowbreak{} \(\{E\mathbin{\Vert} C_{23}^{''}\}\),\allowbreak{} \(\{E\mathbin{\Vert} I\}\),\allowbreak{} \(\{E\mathbin{\Vert} \sigma_{v3}\}\),\allowbreak{} \(\{\Theta\mathbin{\Vert} E\}\),\allowbreak{} \(\{\Theta\mathbin{\Vert} C_{23}^{''}\}\),\allowbreak{} \(\{\Theta\mathbin{\Vert} I\}\),\allowbreak{} \(\{\Theta\mathbin{\Vert} \sigma_{v3}\}\)\(\bigr\}\)}{
  \MOOJointRow{\{E\mathbin{\Vert} E\}}{(\sqrt{3},-1,0)}{0}{0}{(0,0,0)}{(0,0,0)}
  \MOOJointRow{\{E\mathbin{\Vert} C_{3}^{+}\}}{(0,2,0)}{0}{0}{(0,0,0)}{(0,0,0)}
  \MOOJointRow{\{E\mathbin{\Vert} C_{3}^{-}\}}{(-\sqrt{3},-1,0)}{0}{0}{(0,0,0)}{(0,0,0)}
  \MOOJointRow{\{C_{2\perp}\Theta\mathbin{\Vert} E\}}{(-\sqrt{3},1,0)}{0}{0}{(0,0,0)}{(0,0,0)}
  \MOOJointRow{\{C_{2\perp}\Theta\mathbin{\Vert} C_{3}^{+}\}}{(0,-2,0)}{0}{0}{(0,0,0)}{(0,0,0)}
  \MOOJointRow{\{C_{2\perp}\Theta\mathbin{\Vert} C_{3}^{-}\}}{(\sqrt{3},1,0)}{0}{0}{(0,0,0)}{(0,0,0)}
}
\MOOJointClass{6}{c}{\(G_{c}=\bigl\{\)\(\{E\mathbin{\Vert} E\}\),\allowbreak{} \(\{E\mathbin{\Vert} I\}\),\allowbreak{} \(\{\Theta\mathbin{\Vert} E\}\),\allowbreak{} \(\{\Theta\mathbin{\Vert} I\}\),\allowbreak{} \(\{C_{2\perp}\Theta\mathbin{\Vert} C_{23}^{''}\}\),\allowbreak{} \(\{C_{2\perp}\Theta\mathbin{\Vert} \sigma_{v3}\}\),\allowbreak{} \(\{C_{2\perp}\mathbin{\Vert} C_{23}^{''}\}\),\allowbreak{} \(\{C_{2\perp}\mathbin{\Vert} \sigma_{v3}\}\)\(\bigr\}\)}{
  \MOOJointRow{\{E\mathbin{\Vert} E\}}{(n_{x},\sqrt{3} n_{x},n_{z})}{0}{0}{(0,0,0)}{(0,0,0)}
  \MOOJointRow{\{E\mathbin{\Vert} C_{3}^{+}\}}{(-2 n_{x},0,n_{z})}{0}{0}{(0,0,0)}{(0,0,0)}
  \MOOJointRow{\{E\mathbin{\Vert} C_{3}^{-}\}}{(n_{x},-\sqrt{3} n_{x},n_{z})}{0}{0}{(0,0,0)}{(0,0,0)}
  \MOOJointRow{\{E\mathbin{\Vert} C_{23}^{''}\}}{(-n_{x},-\sqrt{3} n_{x},-n_{z})}{0}{0}{(0,0,0)}{(0,0,0)}
  \MOOJointRow{\{E\mathbin{\Vert} C_{2y}\}}{(-n_{x},\sqrt{3} n_{x},-n_{z})}{0}{0}{(0,0,0)}{(0,0,0)}
  \MOOJointRow{\{E\mathbin{\Vert} C_{22}^{''}\}}{(2 n_{x},0,-n_{z})}{0}{0}{(0,0,0)}{(0,0,0)}
}
\MOOJointClass{12}{d}{\(G_{d}=\bigl\{\)\(\{E\mathbin{\Vert} E\}\),\allowbreak{} \(\{E\mathbin{\Vert} I\}\),\allowbreak{} \(\{\Theta\mathbin{\Vert} E\}\),\allowbreak{} \(\{\Theta\mathbin{\Vert} I\}\)\(\bigr\}\)}{
  \MOOJointRow{\{E\mathbin{\Vert} E\}}{(n_{x},n_{y},n_{z})}{0}{0}{(0,0,0)}{(0,0,0)}
  \MOOJointRow{\{E\mathbin{\Vert} C_{3}^{+}\}}{(\frac{-n_{x}-\sqrt{3} n_{y}}{2},\frac{\sqrt{3} n_{x}-n_{y}}{2},n_{z})}{0}{0}{(0,0,0)}{(0,0,0)}
  \MOOJointRow{\{E\mathbin{\Vert} C_{3}^{-}\}}{(\frac{-n_{x}+\sqrt{3} n_{y}}{2},\frac{-\sqrt{3} n_{x}-n_{y}}{2},n_{z})}{0}{0}{(0,0,0)}{(0,0,0)}
  \MOOJointRow{\{E\mathbin{\Vert} C_{23}^{''}\}}{(\frac{n_{x}-\sqrt{3} n_{y}}{2},\frac{-\sqrt{3} n_{x}-n_{y}}{2},-n_{z})}{0}{0}{(0,0,0)}{(0,0,0)}
  \MOOJointRow{\{E\mathbin{\Vert} C_{2y}\}}{(-n_{x},n_{y},-n_{z})}{0}{0}{(0,0,0)}{(0,0,0)}
  \MOOJointRow{\{E\mathbin{\Vert} C_{22}^{''}\}}{(\frac{n_{x}+\sqrt{3} n_{y}}{2},\frac{\sqrt{3} n_{x}-n_{y}}{2},-n_{z})}{0}{0}{(0,0,0)}{(0,0,0)}
  \MOOJointRow{\{C_{2\perp}\Theta\mathbin{\Vert} E\}}{(-n_{x},-n_{y},-n_{z})}{0}{0}{(0,0,0)}{(0,0,0)}
  \MOOJointRow{\{C_{2\perp}\Theta\mathbin{\Vert} C_{3}^{+}\}}{(\frac{n_{x}+\sqrt{3} n_{y}}{2},\frac{-\sqrt{3} n_{x}+n_{y}}{2},-n_{z})}{0}{0}{(0,0,0)}{(0,0,0)}
  \MOOJointRow{\{C_{2\perp}\Theta\mathbin{\Vert} C_{3}^{-}\}}{(\frac{n_{x}-\sqrt{3} n_{y}}{2},\frac{\sqrt{3} n_{x}+n_{y}}{2},-n_{z})}{0}{0}{(0,0,0)}{(0,0,0)}
  \MOOJointRow{\{C_{2\perp}\Theta\mathbin{\Vert} C_{23}^{''}\}}{(\frac{-n_{x}+\sqrt{3} n_{y}}{2},\frac{\sqrt{3} n_{x}+n_{y}}{2},n_{z})}{0}{0}{(0,0,0)}{(0,0,0)}
  \MOOJointRow{\{C_{2\perp}\Theta\mathbin{\Vert} C_{2y}\}}{(n_{x},-n_{y},n_{z})}{0}{0}{(0,0,0)}{(0,0,0)}
  \MOOJointRow{\{C_{2\perp}\Theta\mathbin{\Vert} C_{22}^{''}\}}{(\frac{-n_{x}-\sqrt{3} n_{y}}{2},\frac{-\sqrt{3} n_{x}+n_{y}}{2},n_{z})}{0}{0}{(0,0,0)}{(0,0,0)}
}
\MOOJointEndTable

\MOOJointTable{Wyckoff MOOs and tensorial forms for \mbox{\texttt{168.1.1.1.L}}, \mbox{\texttt{169.1.1.1.L}}, \mbox{\texttt{170.1.1.1.L}}, \mbox{\texttt{171.1.1.1.L}}, \mbox{\texttt{172.1.1.1.L}}, \mbox{\texttt{173.1.1.1.L}}}{tab:magnetic-orientation-119,tab:moo-responses-119}
\MOOJointClass{2}{a}{\(G_{a}=\bigl\{\)\(\{E\mathbin{\Vert} E\}\),\allowbreak{} \(\{E\mathbin{\Vert} C_{3}^{+}\}\),\allowbreak{} \(\{E\mathbin{\Vert} C_{3}^{-}\}\),\allowbreak{} \(\{E\mathbin{\Vert} C_{2z}\}\),\allowbreak{} \(\{E\mathbin{\Vert} C_{6}^{-}\}\),\allowbreak{} \(\{E\mathbin{\Vert} C_{6}^{+}\}\)\(\bigr\}\)}{
  \MOOJointRow{\{E\mathbin{\Vert} E\}}{(0,0,1)}{A}{B}{(0,0,P_{1})}{(0,0,M_{1})}
  \MOOJointRow{\{C_{2\perp}\Theta\mathbin{\Vert} E\}}{(0,0,-1)}{A}{-B}{(0,0,P_{1})}{(0,0,-M_{1})}
}
\MOOJointClass{6}{b}{\(G_{b}=\bigl\{\)\(\{E\mathbin{\Vert} E\}\),\allowbreak{} \(\{C_{2\perp}\Theta\mathbin{\Vert} C_{2z}\}\)\(\bigr\}\)}{
  \MOOJointRow{\{E\mathbin{\Vert} E\}}{(n_{x},n_{y},0)}{A}{0}{(0,0,P_{1})}{(M_{2},M_{1},0)}
  \MOOJointRow{\{E\mathbin{\Vert} C_{3}^{+}\}}{(\frac{-n_{x}-\sqrt{3} n_{y}}{2},\frac{\sqrt{3} n_{x}-n_{y}}{2},0)}{A}{0}{(0,0,P_{1})}{(\frac{-\sqrt{3} M_{1}-M_{2}}{2},\frac{-M_{1}+\sqrt{3} M_{2}}{2},0)}
  \MOOJointRow{\{E\mathbin{\Vert} C_{3}^{-}\}}{(\frac{-n_{x}+\sqrt{3} n_{y}}{2},\frac{-\sqrt{3} n_{x}-n_{y}}{2},0)}{A}{0}{(0,0,P_{1})}{(\frac{\sqrt{3} M_{1}-M_{2}}{2},\frac{-M_{1}-\sqrt{3} M_{2}}{2},0)}
  \MOOJointRow{\{E\mathbin{\Vert} C_{2z}\}}{(-n_{x},-n_{y},0)}{A}{0}{(0,0,P_{1})}{(-M_{2},-M_{1},0)}
  \MOOJointRow{\{E\mathbin{\Vert} C_{6}^{-}\}}{(\frac{n_{x}+\sqrt{3} n_{y}}{2},\frac{-\sqrt{3} n_{x}+n_{y}}{2},0)}{A}{0}{(0,0,P_{1})}{(\frac{\sqrt{3} M_{1}+M_{2}}{2},\frac{M_{1}-\sqrt{3} M_{2}}{2},0)}
  \MOOJointRow{\{E\mathbin{\Vert} C_{6}^{+}\}}{(\frac{n_{x}-\sqrt{3} n_{y}}{2},\frac{\sqrt{3} n_{x}+n_{y}}{2},0)}{A}{0}{(0,0,P_{1})}{(\frac{-\sqrt{3} M_{1}+M_{2}}{2},\frac{M_{1}+\sqrt{3} M_{2}}{2},0)}
}
\MOOJointClass{12}{c}{\(G_{c}=\bigl\{\)\(\{E\mathbin{\Vert} E\}\)\(\bigr\}\)}{
  \MOOJointRow{\{E\mathbin{\Vert} E\}}{(n_{x},n_{y},n_{z})}{A}{B}{(P_{3},P_{2},P_{1})}{(M_{3},M_{2},M_{1})}
  \MOOJointRow{\{E\mathbin{\Vert} C_{3}^{+}\}}{(\frac{-n_{x}-\sqrt{3} n_{y}}{2},\frac{\sqrt{3} n_{x}-n_{y}}{2},n_{z})}{A}{B}{(\frac{-\sqrt{3} P_{2}-P_{3}}{2},\frac{-P_{2}+\sqrt{3} P_{3}}{2},P_{1})}{(\frac{-\sqrt{3} M_{2}-M_{3}}{2},\frac{-M_{2}+\sqrt{3} M_{3}}{2},M_{1})}
  \MOOJointRow{\{E\mathbin{\Vert} C_{3}^{-}\}}{(\frac{-n_{x}+\sqrt{3} n_{y}}{2},\frac{-\sqrt{3} n_{x}-n_{y}}{2},n_{z})}{A}{B}{(\frac{\sqrt{3} P_{2}-P_{3}}{2},\frac{-P_{2}-\sqrt{3} P_{3}}{2},P_{1})}{(\frac{\sqrt{3} M_{2}-M_{3}}{2},\frac{-M_{2}-\sqrt{3} M_{3}}{2},M_{1})}
  \MOOJointRow{\{E\mathbin{\Vert} C_{2z}\}}{(-n_{x},-n_{y},n_{z})}{A}{B}{(-P_{3},-P_{2},P_{1})}{(-M_{3},-M_{2},M_{1})}
  \MOOJointRow{\{E\mathbin{\Vert} C_{6}^{-}\}}{(\frac{n_{x}+\sqrt{3} n_{y}}{2},\frac{-\sqrt{3} n_{x}+n_{y}}{2},n_{z})}{A}{B}{(\frac{\sqrt{3} P_{2}+P_{3}}{2},\frac{P_{2}-\sqrt{3} P_{3}}{2},P_{1})}{(\frac{\sqrt{3} M_{2}+M_{3}}{2},\frac{M_{2}-\sqrt{3} M_{3}}{2},M_{1})}
  \MOOJointRow{\{E\mathbin{\Vert} C_{6}^{+}\}}{(\frac{n_{x}-\sqrt{3} n_{y}}{2},\frac{\sqrt{3} n_{x}+n_{y}}{2},n_{z})}{A}{B}{(\frac{-\sqrt{3} P_{2}+P_{3}}{2},\frac{P_{2}+\sqrt{3} P_{3}}{2},P_{1})}{(\frac{-\sqrt{3} M_{2}+M_{3}}{2},\frac{M_{2}+\sqrt{3} M_{3}}{2},M_{1})}
  \MOOJointRow{\{C_{2\perp}\Theta\mathbin{\Vert} E\}}{(-n_{x},-n_{y},-n_{z})}{A}{-B}{(P_{3},P_{2},P_{1})}{(-M_{3},-M_{2},-M_{1})}
  \MOOJointRow{\{C_{2\perp}\Theta\mathbin{\Vert} C_{3}^{+}\}}{(\frac{n_{x}+\sqrt{3} n_{y}}{2},\frac{-\sqrt{3} n_{x}+n_{y}}{2},-n_{z})}{A}{-B}{(\frac{-\sqrt{3} P_{2}-P_{3}}{2},\frac{-P_{2}+\sqrt{3} P_{3}}{2},P_{1})}{(\frac{\sqrt{3} M_{2}+M_{3}}{2},\frac{M_{2}-\sqrt{3} M_{3}}{2},-M_{1})}
  \MOOJointRow{\{C_{2\perp}\Theta\mathbin{\Vert} C_{3}^{-}\}}{(\frac{n_{x}-\sqrt{3} n_{y}}{2},\frac{\sqrt{3} n_{x}+n_{y}}{2},-n_{z})}{A}{-B}{(\frac{\sqrt{3} P_{2}-P_{3}}{2},\frac{-P_{2}-\sqrt{3} P_{3}}{2},P_{1})}{(\frac{-\sqrt{3} M_{2}+M_{3}}{2},\frac{M_{2}+\sqrt{3} M_{3}}{2},-M_{1})}
  \MOOJointRow{\{C_{2\perp}\Theta\mathbin{\Vert} C_{2z}\}}{(n_{x},n_{y},-n_{z})}{A}{-B}{(-P_{3},-P_{2},P_{1})}{(M_{3},M_{2},-M_{1})}
  \MOOJointRow{\{C_{2\perp}\Theta\mathbin{\Vert} C_{6}^{-}\}}{(\frac{-n_{x}-\sqrt{3} n_{y}}{2},\frac{\sqrt{3} n_{x}-n_{y}}{2},-n_{z})}{A}{-B}{(\frac{\sqrt{3} P_{2}+P_{3}}{2},\frac{P_{2}-\sqrt{3} P_{3}}{2},P_{1})}{(\frac{-\sqrt{3} M_{2}-M_{3}}{2},\frac{-M_{2}+\sqrt{3} M_{3}}{2},-M_{1})}
  \MOOJointRow{\{C_{2\perp}\Theta\mathbin{\Vert} C_{6}^{+}\}}{(\frac{-n_{x}+\sqrt{3} n_{y}}{2},\frac{-\sqrt{3} n_{x}-n_{y}}{2},-n_{z})}{A}{-B}{(\frac{-\sqrt{3} P_{2}+P_{3}}{2},\frac{P_{2}+\sqrt{3} P_{3}}{2},P_{1})}{(\frac{\sqrt{3} M_{2}-M_{3}}{2},\frac{-M_{2}-\sqrt{3} M_{3}}{2},-M_{1})}
}
\MOOJointEndTable

\MOOJointTable{Wyckoff MOOs and tensorial forms for \mbox{\texttt{168.1.2.1.L}}, \mbox{\texttt{169.1.2.1.L}}, \mbox{\texttt{170.1.2.1.L}}, \mbox{\texttt{171.1.2.1.L}}, \mbox{\texttt{172.1.2.1.L}}, \mbox{\texttt{173.1.2.1.L}}}{tab:magnetic-orientation-120,tab:moo-responses-120}
\MOOJointClass{2}{a}{\(G_{a}=\bigl\{\)\(\{E\mathbin{\Vert} E\}\),\allowbreak{} \(\{E\mathbin{\Vert} C_{3}^{+}\}\),\allowbreak{} \(\{E\mathbin{\Vert} C_{3}^{-}\}\),\allowbreak{} \(\{\Theta\mathbin{\Vert} C_{2z}\}\),\allowbreak{} \(\{\Theta\mathbin{\Vert} C_{6}^{-}\}\),\allowbreak{} \(\{\Theta\mathbin{\Vert} C_{6}^{+}\}\)\(\bigr\}\)}{
  \MOOJointRow{\{E\mathbin{\Vert} E\}}{(0,0,1)}{A}{0}{(0,0,P_{1})}{(0,0,0)}
  \MOOJointRow{\{C_{2\perp}\Theta\mathbin{\Vert} E\}}{(0,0,-1)}{A}{0}{(0,0,P_{1})}{(0,0,0)}
}
\MOOJointClass{6}{b}{\(G_{b}=\bigl\{\)\(\{E\mathbin{\Vert} E\}\),\allowbreak{} \(\{C_{2\perp}\mathbin{\Vert} C_{2z}\}\)\(\bigr\}\)}{
  \MOOJointRow{\{E\mathbin{\Vert} E\}}{(n_{x},n_{y},0)}{A}{B}{(0,0,P_{1})}{(0,0,M_{1})}
  \MOOJointRow{\{E\mathbin{\Vert} C_{3}^{+}\}}{(\frac{-n_{x}-\sqrt{3} n_{y}}{2},\frac{\sqrt{3} n_{x}-n_{y}}{2},0)}{A}{B}{(0,0,P_{1})}{(0,0,M_{1})}
  \MOOJointRow{\{E\mathbin{\Vert} C_{3}^{-}\}}{(\frac{-n_{x}+\sqrt{3} n_{y}}{2},\frac{-\sqrt{3} n_{x}-n_{y}}{2},0)}{A}{B}{(0,0,P_{1})}{(0,0,M_{1})}
  \MOOJointRow{\{\Theta\mathbin{\Vert} C_{2z}\}}{(-n_{x},-n_{y},0)}{A}{-B}{(0,0,P_{1})}{(0,0,-M_{1})}
  \MOOJointRow{\{\Theta\mathbin{\Vert} C_{6}^{-}\}}{(\frac{n_{x}+\sqrt{3} n_{y}}{2},\frac{-\sqrt{3} n_{x}+n_{y}}{2},0)}{A}{-B}{(0,0,P_{1})}{(0,0,-M_{1})}
  \MOOJointRow{\{\Theta\mathbin{\Vert} C_{6}^{+}\}}{(\frac{n_{x}-\sqrt{3} n_{y}}{2},\frac{\sqrt{3} n_{x}+n_{y}}{2},0)}{A}{-B}{(0,0,P_{1})}{(0,0,-M_{1})}
}
\MOOJointClass{12}{c}{\(G_{c}=\bigl\{\)\(\{E\mathbin{\Vert} E\}\)\(\bigr\}\)}{
  \MOOJointRow{\{E\mathbin{\Vert} E\}}{(n_{x},n_{y},n_{z})}{A}{B}{(P_{3},P_{2},P_{1})}{(M_{3},M_{2},M_{1})}
  \MOOJointRow{\{E\mathbin{\Vert} C_{3}^{+}\}}{(\frac{-n_{x}-\sqrt{3} n_{y}}{2},\frac{\sqrt{3} n_{x}-n_{y}}{2},n_{z})}{A}{B}{(\frac{-\sqrt{3} P_{2}-P_{3}}{2},\frac{-P_{2}+\sqrt{3} P_{3}}{2},P_{1})}{(\frac{-\sqrt{3} M_{2}-M_{3}}{2},\frac{-M_{2}+\sqrt{3} M_{3}}{2},M_{1})}
  \MOOJointRow{\{E\mathbin{\Vert} C_{3}^{-}\}}{(\frac{-n_{x}+\sqrt{3} n_{y}}{2},\frac{-\sqrt{3} n_{x}-n_{y}}{2},n_{z})}{A}{B}{(\frac{\sqrt{3} P_{2}-P_{3}}{2},\frac{-P_{2}-\sqrt{3} P_{3}}{2},P_{1})}{(\frac{\sqrt{3} M_{2}-M_{3}}{2},\frac{-M_{2}-\sqrt{3} M_{3}}{2},M_{1})}
  \MOOJointRow{\{\Theta\mathbin{\Vert} C_{2z}\}}{(-n_{x},-n_{y},n_{z})}{A}{-B}{(-P_{3},-P_{2},P_{1})}{(M_{3},M_{2},-M_{1})}
  \MOOJointRow{\{\Theta\mathbin{\Vert} C_{6}^{-}\}}{(\frac{n_{x}+\sqrt{3} n_{y}}{2},\frac{-\sqrt{3} n_{x}+n_{y}}{2},n_{z})}{A}{-B}{(\frac{\sqrt{3} P_{2}+P_{3}}{2},\frac{P_{2}-\sqrt{3} P_{3}}{2},P_{1})}{(\frac{-\sqrt{3} M_{2}-M_{3}}{2},\frac{-M_{2}+\sqrt{3} M_{3}}{2},-M_{1})}
  \MOOJointRow{\{\Theta\mathbin{\Vert} C_{6}^{+}\}}{(\frac{n_{x}-\sqrt{3} n_{y}}{2},\frac{\sqrt{3} n_{x}+n_{y}}{2},n_{z})}{A}{-B}{(\frac{-\sqrt{3} P_{2}+P_{3}}{2},\frac{P_{2}+\sqrt{3} P_{3}}{2},P_{1})}{(\frac{\sqrt{3} M_{2}-M_{3}}{2},\frac{-M_{2}-\sqrt{3} M_{3}}{2},-M_{1})}
  \MOOJointRow{\{C_{2\perp}\Theta\mathbin{\Vert} E\}}{(-n_{x},-n_{y},-n_{z})}{A}{-B}{(P_{3},P_{2},P_{1})}{(-M_{3},-M_{2},-M_{1})}
  \MOOJointRow{\{C_{2\perp}\Theta\mathbin{\Vert} C_{3}^{+}\}}{(\frac{n_{x}+\sqrt{3} n_{y}}{2},\frac{-\sqrt{3} n_{x}+n_{y}}{2},-n_{z})}{A}{-B}{(\frac{-\sqrt{3} P_{2}-P_{3}}{2},\frac{-P_{2}+\sqrt{3} P_{3}}{2},P_{1})}{(\frac{\sqrt{3} M_{2}+M_{3}}{2},\frac{M_{2}-\sqrt{3} M_{3}}{2},-M_{1})}
  \MOOJointRow{\{C_{2\perp}\Theta\mathbin{\Vert} C_{3}^{-}\}}{(\frac{n_{x}-\sqrt{3} n_{y}}{2},\frac{\sqrt{3} n_{x}+n_{y}}{2},-n_{z})}{A}{-B}{(\frac{\sqrt{3} P_{2}-P_{3}}{2},\frac{-P_{2}-\sqrt{3} P_{3}}{2},P_{1})}{(\frac{-\sqrt{3} M_{2}+M_{3}}{2},\frac{M_{2}+\sqrt{3} M_{3}}{2},-M_{1})}
  \MOOJointRow{\{C_{2\perp}\mathbin{\Vert} C_{2z}\}}{(n_{x},n_{y},-n_{z})}{A}{B}{(-P_{3},-P_{2},P_{1})}{(-M_{3},-M_{2},M_{1})}
  \MOOJointRow{\{C_{2\perp}\mathbin{\Vert} C_{6}^{-}\}}{(\frac{-n_{x}-\sqrt{3} n_{y}}{2},\frac{\sqrt{3} n_{x}-n_{y}}{2},-n_{z})}{A}{B}{(\frac{\sqrt{3} P_{2}+P_{3}}{2},\frac{P_{2}-\sqrt{3} P_{3}}{2},P_{1})}{(\frac{\sqrt{3} M_{2}+M_{3}}{2},\frac{M_{2}-\sqrt{3} M_{3}}{2},M_{1})}
  \MOOJointRow{\{C_{2\perp}\mathbin{\Vert} C_{6}^{+}\}}{(\frac{-n_{x}+\sqrt{3} n_{y}}{2},\frac{-\sqrt{3} n_{x}-n_{y}}{2},-n_{z})}{A}{B}{(\frac{-\sqrt{3} P_{2}+P_{3}}{2},\frac{P_{2}+\sqrt{3} P_{3}}{2},P_{1})}{(\frac{-\sqrt{3} M_{2}+M_{3}}{2},\frac{M_{2}+\sqrt{3} M_{3}}{2},M_{1})}
}
\MOOJointEndTable

\MOOJointTable{Wyckoff MOOs and tensorial forms for \mbox{\texttt{168.2.1.1.L}}, \mbox{\texttt{168.2.1.2.L}}, \mbox{\texttt{171.2.1.1.L}}, \mbox{\texttt{171.2.1.2.L}}, \mbox{\texttt{172.2.1.1.L}}, \mbox{\texttt{172.2.1.2.L}}}{tab:magnetic-orientation-121,tab:moo-responses-121}
\MOOJointClass{2}{a}{\(G_{a}=\bigl\{\)\(\{E\mathbin{\Vert} E\}\),\allowbreak{} \(\{E\mathbin{\Vert} C_{3}^{+}\}\),\allowbreak{} \(\{E\mathbin{\Vert} C_{3}^{-}\}\),\allowbreak{} \(\{E\mathbin{\Vert} C_{2z}\}\),\allowbreak{} \(\{E\mathbin{\Vert} C_{6}^{-}\}\),\allowbreak{} \(\{E\mathbin{\Vert} C_{6}^{+}\}\),\allowbreak{} \(\{\Theta\mathbin{\Vert} E\}\),\allowbreak{} \(\{\Theta\mathbin{\Vert} C_{3}^{+}\}\),\allowbreak{} \(\{\Theta\mathbin{\Vert} C_{3}^{-}\}\),\allowbreak{} \(\{\Theta\mathbin{\Vert} C_{2z}\}\),\allowbreak{} \(\{\Theta\mathbin{\Vert} C_{6}^{-}\}\),\allowbreak{} \(\{\Theta\mathbin{\Vert} C_{6}^{+}\}\)\(\bigr\}\)}{
  \MOOJointRow{\{E\mathbin{\Vert} E\}}{(0,0,1)}{A}{0}{(0,0,P_{1})}{(0,0,0)}
  \MOOJointRow{\{C_{2\perp}\Theta\mathbin{\Vert} E\}}{(0,0,-1)}{A}{0}{(0,0,P_{1})}{(0,0,0)}
}
\MOOJointClass{6}{b}{\(G_{b}=\bigl\{\)\(\{E\mathbin{\Vert} E\}\),\allowbreak{} \(\{\Theta\mathbin{\Vert} E\}\),\allowbreak{} \(\{C_{2\perp}\Theta\mathbin{\Vert} C_{2z}\}\),\allowbreak{} \(\{C_{2\perp}\mathbin{\Vert} C_{2z}\}\)\(\bigr\}\)}{
  \MOOJointRow{\{E\mathbin{\Vert} E\}}{(n_{x},n_{y},0)}{A}{0}{(0,0,P_{1})}{(0,0,0)}
  \MOOJointRow{\{E\mathbin{\Vert} C_{3}^{+}\}}{(\frac{-n_{x}-\sqrt{3} n_{y}}{2},\frac{\sqrt{3} n_{x}-n_{y}}{2},0)}{A}{0}{(0,0,P_{1})}{(0,0,0)}
  \MOOJointRow{\{E\mathbin{\Vert} C_{3}^{-}\}}{(\frac{-n_{x}+\sqrt{3} n_{y}}{2},\frac{-\sqrt{3} n_{x}-n_{y}}{2},0)}{A}{0}{(0,0,P_{1})}{(0,0,0)}
  \MOOJointRow{\{E\mathbin{\Vert} C_{2z}\}}{(-n_{x},-n_{y},0)}{A}{0}{(0,0,P_{1})}{(0,0,0)}
  \MOOJointRow{\{E\mathbin{\Vert} C_{6}^{-}\}}{(\frac{n_{x}+\sqrt{3} n_{y}}{2},\frac{-\sqrt{3} n_{x}+n_{y}}{2},0)}{A}{0}{(0,0,P_{1})}{(0,0,0)}
  \MOOJointRow{\{E\mathbin{\Vert} C_{6}^{+}\}}{(\frac{n_{x}-\sqrt{3} n_{y}}{2},\frac{\sqrt{3} n_{x}+n_{y}}{2},0)}{A}{0}{(0,0,P_{1})}{(0,0,0)}
}
\MOOJointClass{12}{c}{\(G_{c}=\bigl\{\)\(\{E\mathbin{\Vert} E\}\),\allowbreak{} \(\{\Theta\mathbin{\Vert} E\}\)\(\bigr\}\)}{
  \MOOJointRow{\{E\mathbin{\Vert} E\}}{(n_{x},n_{y},n_{z})}{A}{0}{(P_{3},P_{2},P_{1})}{(0,0,0)}
  \MOOJointRow{\{E\mathbin{\Vert} C_{3}^{+}\}}{(\frac{-n_{x}-\sqrt{3} n_{y}}{2},\frac{\sqrt{3} n_{x}-n_{y}}{2},n_{z})}{A}{0}{(\frac{-\sqrt{3} P_{2}-P_{3}}{2},\frac{-P_{2}+\sqrt{3} P_{3}}{2},P_{1})}{(0,0,0)}
  \MOOJointRow{\{E\mathbin{\Vert} C_{3}^{-}\}}{(\frac{-n_{x}+\sqrt{3} n_{y}}{2},\frac{-\sqrt{3} n_{x}-n_{y}}{2},n_{z})}{A}{0}{(\frac{\sqrt{3} P_{2}-P_{3}}{2},\frac{-P_{2}-\sqrt{3} P_{3}}{2},P_{1})}{(0,0,0)}
  \MOOJointRow{\{E\mathbin{\Vert} C_{2z}\}}{(-n_{x},-n_{y},n_{z})}{A}{0}{(-P_{3},-P_{2},P_{1})}{(0,0,0)}
  \MOOJointRow{\{E\mathbin{\Vert} C_{6}^{-}\}}{(\frac{n_{x}+\sqrt{3} n_{y}}{2},\frac{-\sqrt{3} n_{x}+n_{y}}{2},n_{z})}{A}{0}{(\frac{\sqrt{3} P_{2}+P_{3}}{2},\frac{P_{2}-\sqrt{3} P_{3}}{2},P_{1})}{(0,0,0)}
  \MOOJointRow{\{E\mathbin{\Vert} C_{6}^{+}\}}{(\frac{n_{x}-\sqrt{3} n_{y}}{2},\frac{\sqrt{3} n_{x}+n_{y}}{2},n_{z})}{A}{0}{(\frac{-\sqrt{3} P_{2}+P_{3}}{2},\frac{P_{2}+\sqrt{3} P_{3}}{2},P_{1})}{(0,0,0)}
  \MOOJointRow{\{C_{2\perp}\Theta\mathbin{\Vert} E\}}{(-n_{x},-n_{y},-n_{z})}{A}{0}{(P_{3},P_{2},P_{1})}{(0,0,0)}
  \MOOJointRow{\{C_{2\perp}\Theta\mathbin{\Vert} C_{3}^{+}\}}{(\frac{n_{x}+\sqrt{3} n_{y}}{2},\frac{-\sqrt{3} n_{x}+n_{y}}{2},-n_{z})}{A}{0}{(\frac{-\sqrt{3} P_{2}-P_{3}}{2},\frac{-P_{2}+\sqrt{3} P_{3}}{2},P_{1})}{(0,0,0)}
  \MOOJointRow{\{C_{2\perp}\Theta\mathbin{\Vert} C_{3}^{-}\}}{(\frac{n_{x}-\sqrt{3} n_{y}}{2},\frac{\sqrt{3} n_{x}+n_{y}}{2},-n_{z})}{A}{0}{(\frac{\sqrt{3} P_{2}-P_{3}}{2},\frac{-P_{2}-\sqrt{3} P_{3}}{2},P_{1})}{(0,0,0)}
  \MOOJointRow{\{C_{2\perp}\Theta\mathbin{\Vert} C_{2z}\}}{(n_{x},n_{y},-n_{z})}{A}{0}{(-P_{3},-P_{2},P_{1})}{(0,0,0)}
  \MOOJointRow{\{C_{2\perp}\Theta\mathbin{\Vert} C_{6}^{-}\}}{(\frac{-n_{x}-\sqrt{3} n_{y}}{2},\frac{\sqrt{3} n_{x}-n_{y}}{2},-n_{z})}{A}{0}{(\frac{\sqrt{3} P_{2}+P_{3}}{2},\frac{P_{2}-\sqrt{3} P_{3}}{2},P_{1})}{(0,0,0)}
  \MOOJointRow{\{C_{2\perp}\Theta\mathbin{\Vert} C_{6}^{+}\}}{(\frac{-n_{x}+\sqrt{3} n_{y}}{2},\frac{-\sqrt{3} n_{x}-n_{y}}{2},-n_{z})}{A}{0}{(\frac{-\sqrt{3} P_{2}+P_{3}}{2},\frac{P_{2}+\sqrt{3} P_{3}}{2},P_{1})}{(0,0,0)}
}
\MOOJointEndTable

\MOOJointTable{Wyckoff MOOs and tensorial forms for \mbox{\texttt{174.1.1.1.L}}}{tab:magnetic-orientation-122,tab:moo-responses-122}
\MOOJointClass{2}{a}{\(G_{a}=\bigl\{\)\(\{E\mathbin{\Vert} E\}\),\allowbreak{} \(\{E\mathbin{\Vert} C_{3}^{+}\}\),\allowbreak{} \(\{E\mathbin{\Vert} C_{3}^{-}\}\),\allowbreak{} \(\{E\mathbin{\Vert} \sigma_{z}\}\),\allowbreak{} \(\{E\mathbin{\Vert} S_{3}^{+}\}\),\allowbreak{} \(\{E\mathbin{\Vert} S_{3}^{-}\}\)\(\bigr\}\)}{
  \MOOJointRow{\{E\mathbin{\Vert} E\}}{(0,0,1)}{0}{0}{(0,0,0)}{(0,0,M_{1})}
  \MOOJointRow{\{C_{2\perp}\Theta\mathbin{\Vert} E\}}{(0,0,-1)}{0}{0}{(0,0,0)}{(0,0,-M_{1})}
}
\MOOJointClass{6}{b}{\(G_{b}=\bigl\{\)\(\{E\mathbin{\Vert} E\}\),\allowbreak{} \(\{C_{2\perp}\Theta\mathbin{\Vert} \sigma_{z}\}\)\(\bigr\}\)}{
  \MOOJointRow{\{E\mathbin{\Vert} E\}}{(n_{x},n_{y},0)}{0}{B}{(P_{2},P_{1},0)}{(M_{2},M_{1},0)}
  \MOOJointRow{\{E\mathbin{\Vert} C_{3}^{+}\}}{(\frac{-n_{x}-\sqrt{3} n_{y}}{2},\frac{\sqrt{3} n_{x}-n_{y}}{2},0)}{0}{B}{(\frac{-\sqrt{3} P_{1}-P_{2}}{2},\frac{-P_{1}+\sqrt{3} P_{2}}{2},0)}{(\frac{-\sqrt{3} M_{1}-M_{2}}{2},\frac{-M_{1}+\sqrt{3} M_{2}}{2},0)}
  \MOOJointRow{\{E\mathbin{\Vert} C_{3}^{-}\}}{(\frac{-n_{x}+\sqrt{3} n_{y}}{2},\frac{-\sqrt{3} n_{x}-n_{y}}{2},0)}{0}{B}{(\frac{\sqrt{3} P_{1}-P_{2}}{2},\frac{-P_{1}-\sqrt{3} P_{2}}{2},0)}{(\frac{\sqrt{3} M_{1}-M_{2}}{2},\frac{-M_{1}-\sqrt{3} M_{2}}{2},0)}
  \MOOJointRow{\{E\mathbin{\Vert} \sigma_{z}\}}{(-n_{x},-n_{y},0)}{0}{-B}{(P_{2},P_{1},0)}{(-M_{2},-M_{1},0)}
  \MOOJointRow{\{E\mathbin{\Vert} S_{3}^{+}\}}{(\frac{n_{x}+\sqrt{3} n_{y}}{2},\frac{-\sqrt{3} n_{x}+n_{y}}{2},0)}{0}{-B}{(\frac{-\sqrt{3} P_{1}-P_{2}}{2},\frac{-P_{1}+\sqrt{3} P_{2}}{2},0)}{(\frac{\sqrt{3} M_{1}+M_{2}}{2},\frac{M_{1}-\sqrt{3} M_{2}}{2},0)}
  \MOOJointRow{\{E\mathbin{\Vert} S_{3}^{-}\}}{(\frac{n_{x}-\sqrt{3} n_{y}}{2},\frac{\sqrt{3} n_{x}+n_{y}}{2},0)}{0}{-B}{(\frac{\sqrt{3} P_{1}-P_{2}}{2},\frac{-P_{1}-\sqrt{3} P_{2}}{2},0)}{(\frac{-\sqrt{3} M_{1}+M_{2}}{2},\frac{M_{1}+\sqrt{3} M_{2}}{2},0)}
}
\MOOJointClass{12}{c}{\(G_{c}=\bigl\{\)\(\{E\mathbin{\Vert} E\}\)\(\bigr\}\)}{
  \MOOJointRow{\{E\mathbin{\Vert} E\}}{(n_{x},n_{y},n_{z})}{A}{B}{(P_{3},P_{2},P_{1})}{(M_{3},M_{2},M_{1})}
  \MOOJointRow{\{E\mathbin{\Vert} C_{3}^{+}\}}{(\frac{-n_{x}-\sqrt{3} n_{y}}{2},\frac{\sqrt{3} n_{x}-n_{y}}{2},n_{z})}{A}{B}{(\frac{-\sqrt{3} P_{2}-P_{3}}{2},\frac{-P_{2}+\sqrt{3} P_{3}}{2},P_{1})}{(\frac{-\sqrt{3} M_{2}-M_{3}}{2},\frac{-M_{2}+\sqrt{3} M_{3}}{2},M_{1})}
  \MOOJointRow{\{E\mathbin{\Vert} C_{3}^{-}\}}{(\frac{-n_{x}+\sqrt{3} n_{y}}{2},\frac{-\sqrt{3} n_{x}-n_{y}}{2},n_{z})}{A}{B}{(\frac{\sqrt{3} P_{2}-P_{3}}{2},\frac{-P_{2}-\sqrt{3} P_{3}}{2},P_{1})}{(\frac{\sqrt{3} M_{2}-M_{3}}{2},\frac{-M_{2}-\sqrt{3} M_{3}}{2},M_{1})}
  \MOOJointRow{\{E\mathbin{\Vert} \sigma_{z}\}}{(-n_{x},-n_{y},n_{z})}{-A}{-B}{(P_{3},P_{2},-P_{1})}{(-M_{3},-M_{2},M_{1})}
  \MOOJointRow{\{E\mathbin{\Vert} S_{3}^{+}\}}{(\frac{n_{x}+\sqrt{3} n_{y}}{2},\frac{-\sqrt{3} n_{x}+n_{y}}{2},n_{z})}{-A}{-B}{(\frac{-\sqrt{3} P_{2}-P_{3}}{2},\frac{-P_{2}+\sqrt{3} P_{3}}{2},-P_{1})}{(\frac{\sqrt{3} M_{2}+M_{3}}{2},\frac{M_{2}-\sqrt{3} M_{3}}{2},M_{1})}
  \MOOJointRow{\{E\mathbin{\Vert} S_{3}^{-}\}}{(\frac{n_{x}-\sqrt{3} n_{y}}{2},\frac{\sqrt{3} n_{x}+n_{y}}{2},n_{z})}{-A}{-B}{(\frac{\sqrt{3} P_{2}-P_{3}}{2},\frac{-P_{2}-\sqrt{3} P_{3}}{2},-P_{1})}{(\frac{-\sqrt{3} M_{2}+M_{3}}{2},\frac{M_{2}+\sqrt{3} M_{3}}{2},M_{1})}
  \MOOJointRow{\{C_{2\perp}\Theta\mathbin{\Vert} E\}}{(-n_{x},-n_{y},-n_{z})}{A}{-B}{(P_{3},P_{2},P_{1})}{(-M_{3},-M_{2},-M_{1})}
  \MOOJointRow{\{C_{2\perp}\Theta\mathbin{\Vert} C_{3}^{+}\}}{(\frac{n_{x}+\sqrt{3} n_{y}}{2},\frac{-\sqrt{3} n_{x}+n_{y}}{2},-n_{z})}{A}{-B}{(\frac{-\sqrt{3} P_{2}-P_{3}}{2},\frac{-P_{2}+\sqrt{3} P_{3}}{2},P_{1})}{(\frac{\sqrt{3} M_{2}+M_{3}}{2},\frac{M_{2}-\sqrt{3} M_{3}}{2},-M_{1})}
  \MOOJointRow{\{C_{2\perp}\Theta\mathbin{\Vert} C_{3}^{-}\}}{(\frac{n_{x}-\sqrt{3} n_{y}}{2},\frac{\sqrt{3} n_{x}+n_{y}}{2},-n_{z})}{A}{-B}{(\frac{\sqrt{3} P_{2}-P_{3}}{2},\frac{-P_{2}-\sqrt{3} P_{3}}{2},P_{1})}{(\frac{-\sqrt{3} M_{2}+M_{3}}{2},\frac{M_{2}+\sqrt{3} M_{3}}{2},-M_{1})}
  \MOOJointRow{\{C_{2\perp}\Theta\mathbin{\Vert} \sigma_{z}\}}{(n_{x},n_{y},-n_{z})}{-A}{B}{(P_{3},P_{2},-P_{1})}{(M_{3},M_{2},-M_{1})}
  \MOOJointRow{\{C_{2\perp}\Theta\mathbin{\Vert} S_{3}^{+}\}}{(\frac{-n_{x}-\sqrt{3} n_{y}}{2},\frac{\sqrt{3} n_{x}-n_{y}}{2},-n_{z})}{-A}{B}{(\frac{-\sqrt{3} P_{2}-P_{3}}{2},\frac{-P_{2}+\sqrt{3} P_{3}}{2},-P_{1})}{(\frac{-\sqrt{3} M_{2}-M_{3}}{2},\frac{-M_{2}+\sqrt{3} M_{3}}{2},-M_{1})}
  \MOOJointRow{\{C_{2\perp}\Theta\mathbin{\Vert} S_{3}^{-}\}}{(\frac{-n_{x}+\sqrt{3} n_{y}}{2},\frac{-\sqrt{3} n_{x}-n_{y}}{2},-n_{z})}{-A}{B}{(\frac{\sqrt{3} P_{2}-P_{3}}{2},\frac{-P_{2}-\sqrt{3} P_{3}}{2},-P_{1})}{(\frac{\sqrt{3} M_{2}-M_{3}}{2},\frac{-M_{2}-\sqrt{3} M_{3}}{2},-M_{1})}
}
\MOOJointEndTable

\MOOJointTable{Wyckoff MOOs and tensorial forms for \mbox{\texttt{174.1.2.1.L}}}{tab:magnetic-orientation-123,tab:moo-responses-123}
\MOOJointClass{2}{a}{\(G_{a}=\bigl\{\)\(\{E\mathbin{\Vert} E\}\),\allowbreak{} \(\{E\mathbin{\Vert} C_{3}^{+}\}\),\allowbreak{} \(\{E\mathbin{\Vert} C_{3}^{-}\}\),\allowbreak{} \(\{\Theta\mathbin{\Vert} \sigma_{z}\}\),\allowbreak{} \(\{\Theta\mathbin{\Vert} S_{3}^{+}\}\),\allowbreak{} \(\{\Theta\mathbin{\Vert} S_{3}^{-}\}\)\(\bigr\}\)}{
  \MOOJointRow{\{E\mathbin{\Vert} E\}}{(0,0,1)}{0}{B}{(0,0,0)}{(0,0,0)}
  \MOOJointRow{\{C_{2\perp}\Theta\mathbin{\Vert} E\}}{(0,0,-1)}{0}{-B}{(0,0,0)}{(0,0,0)}
}
\MOOJointClass{6}{b}{\(G_{b}=\bigl\{\)\(\{E\mathbin{\Vert} E\}\),\allowbreak{} \(\{C_{2\perp}\mathbin{\Vert} \sigma_{z}\}\)\(\bigr\}\)}{
  \MOOJointRow{\{E\mathbin{\Vert} E\}}{(n_{x},n_{y},0)}{0}{0}{(P_{2},P_{1},0)}{(0,0,M_{1})}
  \MOOJointRow{\{E\mathbin{\Vert} C_{3}^{+}\}}{(\frac{-n_{x}-\sqrt{3} n_{y}}{2},\frac{\sqrt{3} n_{x}-n_{y}}{2},0)}{0}{0}{(\frac{-\sqrt{3} P_{1}-P_{2}}{2},\frac{-P_{1}+\sqrt{3} P_{2}}{2},0)}{(0,0,M_{1})}
  \MOOJointRow{\{E\mathbin{\Vert} C_{3}^{-}\}}{(\frac{-n_{x}+\sqrt{3} n_{y}}{2},\frac{-\sqrt{3} n_{x}-n_{y}}{2},0)}{0}{0}{(\frac{\sqrt{3} P_{1}-P_{2}}{2},\frac{-P_{1}-\sqrt{3} P_{2}}{2},0)}{(0,0,M_{1})}
  \MOOJointRow{\{\Theta\mathbin{\Vert} \sigma_{z}\}}{(-n_{x},-n_{y},0)}{0}{0}{(P_{2},P_{1},0)}{(0,0,-M_{1})}
  \MOOJointRow{\{\Theta\mathbin{\Vert} S_{3}^{+}\}}{(\frac{n_{x}+\sqrt{3} n_{y}}{2},\frac{-\sqrt{3} n_{x}+n_{y}}{2},0)}{0}{0}{(\frac{-\sqrt{3} P_{1}-P_{2}}{2},\frac{-P_{1}+\sqrt{3} P_{2}}{2},0)}{(0,0,-M_{1})}
  \MOOJointRow{\{\Theta\mathbin{\Vert} S_{3}^{-}\}}{(\frac{n_{x}-\sqrt{3} n_{y}}{2},\frac{\sqrt{3} n_{x}+n_{y}}{2},0)}{0}{0}{(\frac{\sqrt{3} P_{1}-P_{2}}{2},\frac{-P_{1}-\sqrt{3} P_{2}}{2},0)}{(0,0,-M_{1})}
}
\MOOJointClass{12}{c}{\(G_{c}=\bigl\{\)\(\{E\mathbin{\Vert} E\}\)\(\bigr\}\)}{
  \MOOJointRow{\{E\mathbin{\Vert} E\}}{(n_{x},n_{y},n_{z})}{A}{B}{(P_{3},P_{2},P_{1})}{(M_{3},M_{2},M_{1})}
  \MOOJointRow{\{E\mathbin{\Vert} C_{3}^{+}\}}{(\frac{-n_{x}-\sqrt{3} n_{y}}{2},\frac{\sqrt{3} n_{x}-n_{y}}{2},n_{z})}{A}{B}{(\frac{-\sqrt{3} P_{2}-P_{3}}{2},\frac{-P_{2}+\sqrt{3} P_{3}}{2},P_{1})}{(\frac{-\sqrt{3} M_{2}-M_{3}}{2},\frac{-M_{2}+\sqrt{3} M_{3}}{2},M_{1})}
  \MOOJointRow{\{E\mathbin{\Vert} C_{3}^{-}\}}{(\frac{-n_{x}+\sqrt{3} n_{y}}{2},\frac{-\sqrt{3} n_{x}-n_{y}}{2},n_{z})}{A}{B}{(\frac{\sqrt{3} P_{2}-P_{3}}{2},\frac{-P_{2}-\sqrt{3} P_{3}}{2},P_{1})}{(\frac{\sqrt{3} M_{2}-M_{3}}{2},\frac{-M_{2}-\sqrt{3} M_{3}}{2},M_{1})}
  \MOOJointRow{\{\Theta\mathbin{\Vert} \sigma_{z}\}}{(-n_{x},-n_{y},n_{z})}{-A}{B}{(P_{3},P_{2},-P_{1})}{(M_{3},M_{2},-M_{1})}
  \MOOJointRow{\{\Theta\mathbin{\Vert} S_{3}^{+}\}}{(\frac{n_{x}+\sqrt{3} n_{y}}{2},\frac{-\sqrt{3} n_{x}+n_{y}}{2},n_{z})}{-A}{B}{(\frac{-\sqrt{3} P_{2}-P_{3}}{2},\frac{-P_{2}+\sqrt{3} P_{3}}{2},-P_{1})}{(\frac{-\sqrt{3} M_{2}-M_{3}}{2},\frac{-M_{2}+\sqrt{3} M_{3}}{2},-M_{1})}
  \MOOJointRow{\{\Theta\mathbin{\Vert} S_{3}^{-}\}}{(\frac{n_{x}-\sqrt{3} n_{y}}{2},\frac{\sqrt{3} n_{x}+n_{y}}{2},n_{z})}{-A}{B}{(\frac{\sqrt{3} P_{2}-P_{3}}{2},\frac{-P_{2}-\sqrt{3} P_{3}}{2},-P_{1})}{(\frac{\sqrt{3} M_{2}-M_{3}}{2},\frac{-M_{2}-\sqrt{3} M_{3}}{2},-M_{1})}
  \MOOJointRow{\{C_{2\perp}\Theta\mathbin{\Vert} E\}}{(-n_{x},-n_{y},-n_{z})}{A}{-B}{(P_{3},P_{2},P_{1})}{(-M_{3},-M_{2},-M_{1})}
  \MOOJointRow{\{C_{2\perp}\Theta\mathbin{\Vert} C_{3}^{+}\}}{(\frac{n_{x}+\sqrt{3} n_{y}}{2},\frac{-\sqrt{3} n_{x}+n_{y}}{2},-n_{z})}{A}{-B}{(\frac{-\sqrt{3} P_{2}-P_{3}}{2},\frac{-P_{2}+\sqrt{3} P_{3}}{2},P_{1})}{(\frac{\sqrt{3} M_{2}+M_{3}}{2},\frac{M_{2}-\sqrt{3} M_{3}}{2},-M_{1})}
  \MOOJointRow{\{C_{2\perp}\Theta\mathbin{\Vert} C_{3}^{-}\}}{(\frac{n_{x}-\sqrt{3} n_{y}}{2},\frac{\sqrt{3} n_{x}+n_{y}}{2},-n_{z})}{A}{-B}{(\frac{\sqrt{3} P_{2}-P_{3}}{2},\frac{-P_{2}-\sqrt{3} P_{3}}{2},P_{1})}{(\frac{-\sqrt{3} M_{2}+M_{3}}{2},\frac{M_{2}+\sqrt{3} M_{3}}{2},-M_{1})}
  \MOOJointRow{\{C_{2\perp}\mathbin{\Vert} \sigma_{z}\}}{(n_{x},n_{y},-n_{z})}{-A}{-B}{(P_{3},P_{2},-P_{1})}{(-M_{3},-M_{2},M_{1})}
  \MOOJointRow{\{C_{2\perp}\mathbin{\Vert} S_{3}^{+}\}}{(\frac{-n_{x}-\sqrt{3} n_{y}}{2},\frac{\sqrt{3} n_{x}-n_{y}}{2},-n_{z})}{-A}{-B}{(\frac{-\sqrt{3} P_{2}-P_{3}}{2},\frac{-P_{2}+\sqrt{3} P_{3}}{2},-P_{1})}{(\frac{\sqrt{3} M_{2}+M_{3}}{2},\frac{M_{2}-\sqrt{3} M_{3}}{2},M_{1})}
  \MOOJointRow{\{C_{2\perp}\mathbin{\Vert} S_{3}^{-}\}}{(\frac{-n_{x}+\sqrt{3} n_{y}}{2},\frac{-\sqrt{3} n_{x}-n_{y}}{2},-n_{z})}{-A}{-B}{(\frac{\sqrt{3} P_{2}-P_{3}}{2},\frac{-P_{2}-\sqrt{3} P_{3}}{2},-P_{1})}{(\frac{-\sqrt{3} M_{2}+M_{3}}{2},\frac{M_{2}+\sqrt{3} M_{3}}{2},M_{1})}
}
\MOOJointEndTable

\MOOJointTable{Wyckoff MOOs and tensorial forms for \mbox{\texttt{174.2.1.1.L}}}{tab:magnetic-orientation-124,tab:moo-responses-124}
\MOOJointClass{2}{a}{\(G_{a}=\bigl\{\)\(\{E\mathbin{\Vert} E\}\),\allowbreak{} \(\{E\mathbin{\Vert} C_{3}^{+}\}\),\allowbreak{} \(\{E\mathbin{\Vert} C_{3}^{-}\}\),\allowbreak{} \(\{E\mathbin{\Vert} \sigma_{z}\}\),\allowbreak{} \(\{E\mathbin{\Vert} S_{3}^{+}\}\),\allowbreak{} \(\{E\mathbin{\Vert} S_{3}^{-}\}\),\allowbreak{} \(\{\Theta\mathbin{\Vert} E\}\),\allowbreak{} \(\{\Theta\mathbin{\Vert} C_{3}^{+}\}\),\allowbreak{} \(\{\Theta\mathbin{\Vert} C_{3}^{-}\}\),\allowbreak{} \(\{\Theta\mathbin{\Vert} \sigma_{z}\}\),\allowbreak{} \(\{\Theta\mathbin{\Vert} S_{3}^{+}\}\),\allowbreak{} \(\{\Theta\mathbin{\Vert} S_{3}^{-}\}\)\(\bigr\}\)}{
  \MOOJointRow{\{E\mathbin{\Vert} E\}}{(0,0,1)}{0}{0}{(0,0,0)}{(0,0,0)}
  \MOOJointRow{\{C_{2\perp}\Theta\mathbin{\Vert} E\}}{(0,0,-1)}{0}{0}{(0,0,0)}{(0,0,0)}
}
\MOOJointClass{6}{b}{\(G_{b}=\bigl\{\)\(\{E\mathbin{\Vert} E\}\),\allowbreak{} \(\{\Theta\mathbin{\Vert} E\}\),\allowbreak{} \(\{C_{2\perp}\Theta\mathbin{\Vert} \sigma_{z}\}\),\allowbreak{} \(\{C_{2\perp}\mathbin{\Vert} \sigma_{z}\}\)\(\bigr\}\)}{
  \MOOJointRow{\{E\mathbin{\Vert} E\}}{(n_{x},n_{y},0)}{0}{0}{(P_{2},P_{1},0)}{(0,0,0)}
  \MOOJointRow{\{E\mathbin{\Vert} C_{3}^{+}\}}{(\frac{-n_{x}-\sqrt{3} n_{y}}{2},\frac{\sqrt{3} n_{x}-n_{y}}{2},0)}{0}{0}{(\frac{-\sqrt{3} P_{1}-P_{2}}{2},\frac{-P_{1}+\sqrt{3} P_{2}}{2},0)}{(0,0,0)}
  \MOOJointRow{\{E\mathbin{\Vert} C_{3}^{-}\}}{(\frac{-n_{x}+\sqrt{3} n_{y}}{2},\frac{-\sqrt{3} n_{x}-n_{y}}{2},0)}{0}{0}{(\frac{\sqrt{3} P_{1}-P_{2}}{2},\frac{-P_{1}-\sqrt{3} P_{2}}{2},0)}{(0,0,0)}
  \MOOJointRow{\{E\mathbin{\Vert} \sigma_{z}\}}{(-n_{x},-n_{y},0)}{0}{0}{(P_{2},P_{1},0)}{(0,0,0)}
  \MOOJointRow{\{E\mathbin{\Vert} S_{3}^{+}\}}{(\frac{n_{x}+\sqrt{3} n_{y}}{2},\frac{-\sqrt{3} n_{x}+n_{y}}{2},0)}{0}{0}{(\frac{-\sqrt{3} P_{1}-P_{2}}{2},\frac{-P_{1}+\sqrt{3} P_{2}}{2},0)}{(0,0,0)}
  \MOOJointRow{\{E\mathbin{\Vert} S_{3}^{-}\}}{(\frac{n_{x}-\sqrt{3} n_{y}}{2},\frac{\sqrt{3} n_{x}+n_{y}}{2},0)}{0}{0}{(\frac{\sqrt{3} P_{1}-P_{2}}{2},\frac{-P_{1}-\sqrt{3} P_{2}}{2},0)}{(0,0,0)}
}
\MOOJointClass{12}{c}{\(G_{c}=\bigl\{\)\(\{E\mathbin{\Vert} E\}\),\allowbreak{} \(\{\Theta\mathbin{\Vert} E\}\)\(\bigr\}\)}{
  \MOOJointRow{\{E\mathbin{\Vert} E\}}{(n_{x},n_{y},n_{z})}{A}{0}{(P_{3},P_{2},P_{1})}{(0,0,0)}
  \MOOJointRow{\{E\mathbin{\Vert} C_{3}^{+}\}}{(\frac{-n_{x}-\sqrt{3} n_{y}}{2},\frac{\sqrt{3} n_{x}-n_{y}}{2},n_{z})}{A}{0}{(\frac{-\sqrt{3} P_{2}-P_{3}}{2},\frac{-P_{2}+\sqrt{3} P_{3}}{2},P_{1})}{(0,0,0)}
  \MOOJointRow{\{E\mathbin{\Vert} C_{3}^{-}\}}{(\frac{-n_{x}+\sqrt{3} n_{y}}{2},\frac{-\sqrt{3} n_{x}-n_{y}}{2},n_{z})}{A}{0}{(\frac{\sqrt{3} P_{2}-P_{3}}{2},\frac{-P_{2}-\sqrt{3} P_{3}}{2},P_{1})}{(0,0,0)}
  \MOOJointRow{\{E\mathbin{\Vert} \sigma_{z}\}}{(-n_{x},-n_{y},n_{z})}{-A}{0}{(P_{3},P_{2},-P_{1})}{(0,0,0)}
  \MOOJointRow{\{E\mathbin{\Vert} S_{3}^{+}\}}{(\frac{n_{x}+\sqrt{3} n_{y}}{2},\frac{-\sqrt{3} n_{x}+n_{y}}{2},n_{z})}{-A}{0}{(\frac{-\sqrt{3} P_{2}-P_{3}}{2},\frac{-P_{2}+\sqrt{3} P_{3}}{2},-P_{1})}{(0,0,0)}
  \MOOJointRow{\{E\mathbin{\Vert} S_{3}^{-}\}}{(\frac{n_{x}-\sqrt{3} n_{y}}{2},\frac{\sqrt{3} n_{x}+n_{y}}{2},n_{z})}{-A}{0}{(\frac{\sqrt{3} P_{2}-P_{3}}{2},\frac{-P_{2}-\sqrt{3} P_{3}}{2},-P_{1})}{(0,0,0)}
  \MOOJointRow{\{C_{2\perp}\Theta\mathbin{\Vert} E\}}{(-n_{x},-n_{y},-n_{z})}{A}{0}{(P_{3},P_{2},P_{1})}{(0,0,0)}
  \MOOJointRow{\{C_{2\perp}\Theta\mathbin{\Vert} C_{3}^{+}\}}{(\frac{n_{x}+\sqrt{3} n_{y}}{2},\frac{-\sqrt{3} n_{x}+n_{y}}{2},-n_{z})}{A}{0}{(\frac{-\sqrt{3} P_{2}-P_{3}}{2},\frac{-P_{2}+\sqrt{3} P_{3}}{2},P_{1})}{(0,0,0)}
  \MOOJointRow{\{C_{2\perp}\Theta\mathbin{\Vert} C_{3}^{-}\}}{(\frac{n_{x}-\sqrt{3} n_{y}}{2},\frac{\sqrt{3} n_{x}+n_{y}}{2},-n_{z})}{A}{0}{(\frac{\sqrt{3} P_{2}-P_{3}}{2},\frac{-P_{2}-\sqrt{3} P_{3}}{2},P_{1})}{(0,0,0)}
  \MOOJointRow{\{C_{2\perp}\Theta\mathbin{\Vert} \sigma_{z}\}}{(n_{x},n_{y},-n_{z})}{-A}{0}{(P_{3},P_{2},-P_{1})}{(0,0,0)}
  \MOOJointRow{\{C_{2\perp}\Theta\mathbin{\Vert} S_{3}^{+}\}}{(\frac{-n_{x}-\sqrt{3} n_{y}}{2},\frac{\sqrt{3} n_{x}-n_{y}}{2},-n_{z})}{-A}{0}{(\frac{-\sqrt{3} P_{2}-P_{3}}{2},\frac{-P_{2}+\sqrt{3} P_{3}}{2},-P_{1})}{(0,0,0)}
  \MOOJointRow{\{C_{2\perp}\Theta\mathbin{\Vert} S_{3}^{-}\}}{(\frac{-n_{x}+\sqrt{3} n_{y}}{2},\frac{-\sqrt{3} n_{x}-n_{y}}{2},-n_{z})}{-A}{0}{(\frac{\sqrt{3} P_{2}-P_{3}}{2},\frac{-P_{2}-\sqrt{3} P_{3}}{2},-P_{1})}{(0,0,0)}
}
\MOOJointEndTable

\MOOJointTable{Wyckoff MOOs and tensorial forms for \mbox{\texttt{175.1.1.1.L}}, \mbox{\texttt{176.1.1.1.L}}}{tab:magnetic-orientation-125,tab:moo-responses-125}
\MOOJointClass{2}{a}{\(G_{a}=\bigl\{\)\(\{E\mathbin{\Vert} E\}\),\allowbreak{} \(\{E\mathbin{\Vert} C_{3}^{+}\}\),\allowbreak{} \(\{E\mathbin{\Vert} C_{3}^{-}\}\),\allowbreak{} \(\{E\mathbin{\Vert} C_{2z}\}\),\allowbreak{} \(\{E\mathbin{\Vert} C_{6}^{-}\}\),\allowbreak{} \(\{E\mathbin{\Vert} C_{6}^{+}\}\),\allowbreak{} \(\{E\mathbin{\Vert} I\}\),\allowbreak{} \(\{E\mathbin{\Vert} S_{6}^{-}\}\),\allowbreak{} \(\{E\mathbin{\Vert} S_{6}^{+}\}\),\allowbreak{} \(\{E\mathbin{\Vert} \sigma_{z}\}\),\allowbreak{} \(\{E\mathbin{\Vert} S_{3}^{+}\}\),\allowbreak{} \(\{E\mathbin{\Vert} S_{3}^{-}\}\)\(\bigr\}\)}{
  \MOOJointRow{\{E\mathbin{\Vert} E\}}{(0,0,1)}{0}{0}{(0,0,0)}{(0,0,M_{1})}
  \MOOJointRow{\{C_{2\perp}\Theta\mathbin{\Vert} E\}}{(0,0,-1)}{0}{0}{(0,0,0)}{(0,0,-M_{1})}
}
\MOOJointClass{6}{b}{\(G_{b}=\bigl\{\)\(\{E\mathbin{\Vert} E\}\),\allowbreak{} \(\{E\mathbin{\Vert} I\}\),\allowbreak{} \(\{C_{2\perp}\Theta\mathbin{\Vert} C_{2z}\}\),\allowbreak{} \(\{C_{2\perp}\Theta\mathbin{\Vert} \sigma_{z}\}\)\(\bigr\}\)}{
  \MOOJointRow{\{E\mathbin{\Vert} E\}}{(n_{x},n_{y},0)}{0}{0}{(0,0,0)}{(M_{2},M_{1},0)}
  \MOOJointRow{\{E\mathbin{\Vert} C_{3}^{+}\}}{(\frac{-n_{x}-\sqrt{3} n_{y}}{2},\frac{\sqrt{3} n_{x}-n_{y}}{2},0)}{0}{0}{(0,0,0)}{(\frac{-\sqrt{3} M_{1}-M_{2}}{2},\frac{-M_{1}+\sqrt{3} M_{2}}{2},0)}
  \MOOJointRow{\{E\mathbin{\Vert} C_{3}^{-}\}}{(\frac{-n_{x}+\sqrt{3} n_{y}}{2},\frac{-\sqrt{3} n_{x}-n_{y}}{2},0)}{0}{0}{(0,0,0)}{(\frac{\sqrt{3} M_{1}-M_{2}}{2},\frac{-M_{1}-\sqrt{3} M_{2}}{2},0)}
  \MOOJointRow{\{E\mathbin{\Vert} C_{2z}\}}{(-n_{x},-n_{y},0)}{0}{0}{(0,0,0)}{(-M_{2},-M_{1},0)}
  \MOOJointRow{\{E\mathbin{\Vert} C_{6}^{-}\}}{(\frac{n_{x}+\sqrt{3} n_{y}}{2},\frac{-\sqrt{3} n_{x}+n_{y}}{2},0)}{0}{0}{(0,0,0)}{(\frac{\sqrt{3} M_{1}+M_{2}}{2},\frac{M_{1}-\sqrt{3} M_{2}}{2},0)}
  \MOOJointRow{\{E\mathbin{\Vert} C_{6}^{+}\}}{(\frac{n_{x}-\sqrt{3} n_{y}}{2},\frac{\sqrt{3} n_{x}+n_{y}}{2},0)}{0}{0}{(0,0,0)}{(\frac{-\sqrt{3} M_{1}+M_{2}}{2},\frac{M_{1}+\sqrt{3} M_{2}}{2},0)}
}
\MOOJointClass{12}{c}{\(G_{c}=\bigl\{\)\(\{E\mathbin{\Vert} E\}\),\allowbreak{} \(\{E\mathbin{\Vert} I\}\)\(\bigr\}\)}{
  \MOOJointRow{\{E\mathbin{\Vert} E\}}{(n_{x},n_{y},n_{z})}{0}{0}{(0,0,0)}{(M_{3},M_{2},M_{1})}
  \MOOJointRow{\{E\mathbin{\Vert} C_{3}^{+}\}}{(\frac{-n_{x}-\sqrt{3} n_{y}}{2},\frac{\sqrt{3} n_{x}-n_{y}}{2},n_{z})}{0}{0}{(0,0,0)}{(\frac{-\sqrt{3} M_{2}-M_{3}}{2},\frac{-M_{2}+\sqrt{3} M_{3}}{2},M_{1})}
  \MOOJointRow{\{E\mathbin{\Vert} C_{3}^{-}\}}{(\frac{-n_{x}+\sqrt{3} n_{y}}{2},\frac{-\sqrt{3} n_{x}-n_{y}}{2},n_{z})}{0}{0}{(0,0,0)}{(\frac{\sqrt{3} M_{2}-M_{3}}{2},\frac{-M_{2}-\sqrt{3} M_{3}}{2},M_{1})}
  \MOOJointRow{\{E\mathbin{\Vert} C_{2z}\}}{(-n_{x},-n_{y},n_{z})}{0}{0}{(0,0,0)}{(-M_{3},-M_{2},M_{1})}
  \MOOJointRow{\{E\mathbin{\Vert} C_{6}^{-}\}}{(\frac{n_{x}+\sqrt{3} n_{y}}{2},\frac{-\sqrt{3} n_{x}+n_{y}}{2},n_{z})}{0}{0}{(0,0,0)}{(\frac{\sqrt{3} M_{2}+M_{3}}{2},\frac{M_{2}-\sqrt{3} M_{3}}{2},M_{1})}
  \MOOJointRow{\{E\mathbin{\Vert} C_{6}^{+}\}}{(\frac{n_{x}-\sqrt{3} n_{y}}{2},\frac{\sqrt{3} n_{x}+n_{y}}{2},n_{z})}{0}{0}{(0,0,0)}{(\frac{-\sqrt{3} M_{2}+M_{3}}{2},\frac{M_{2}+\sqrt{3} M_{3}}{2},M_{1})}
  \MOOJointRow{\{C_{2\perp}\Theta\mathbin{\Vert} E\}}{(-n_{x},-n_{y},-n_{z})}{0}{0}{(0,0,0)}{(-M_{3},-M_{2},-M_{1})}
  \MOOJointRow{\{C_{2\perp}\Theta\mathbin{\Vert} C_{3}^{+}\}}{(\frac{n_{x}+\sqrt{3} n_{y}}{2},\frac{-\sqrt{3} n_{x}+n_{y}}{2},-n_{z})}{0}{0}{(0,0,0)}{(\frac{\sqrt{3} M_{2}+M_{3}}{2},\frac{M_{2}-\sqrt{3} M_{3}}{2},-M_{1})}
  \MOOJointRow{\{C_{2\perp}\Theta\mathbin{\Vert} C_{3}^{-}\}}{(\frac{n_{x}-\sqrt{3} n_{y}}{2},\frac{\sqrt{3} n_{x}+n_{y}}{2},-n_{z})}{0}{0}{(0,0,0)}{(\frac{-\sqrt{3} M_{2}+M_{3}}{2},\frac{M_{2}+\sqrt{3} M_{3}}{2},-M_{1})}
  \MOOJointRow{\{C_{2\perp}\Theta\mathbin{\Vert} C_{2z}\}}{(n_{x},n_{y},-n_{z})}{0}{0}{(0,0,0)}{(M_{3},M_{2},-M_{1})}
  \MOOJointRow{\{C_{2\perp}\Theta\mathbin{\Vert} C_{6}^{-}\}}{(\frac{-n_{x}-\sqrt{3} n_{y}}{2},\frac{\sqrt{3} n_{x}-n_{y}}{2},-n_{z})}{0}{0}{(0,0,0)}{(\frac{-\sqrt{3} M_{2}-M_{3}}{2},\frac{-M_{2}+\sqrt{3} M_{3}}{2},-M_{1})}
  \MOOJointRow{\{C_{2\perp}\Theta\mathbin{\Vert} C_{6}^{+}\}}{(\frac{-n_{x}+\sqrt{3} n_{y}}{2},\frac{-\sqrt{3} n_{x}-n_{y}}{2},-n_{z})}{0}{0}{(0,0,0)}{(\frac{\sqrt{3} M_{2}-M_{3}}{2},\frac{-M_{2}-\sqrt{3} M_{3}}{2},-M_{1})}
}
\MOOJointEndTable

\MOOJointTable{Wyckoff MOOs and tensorial forms for \mbox{\texttt{175.1.2.1.L}}, \mbox{\texttt{176.1.2.1.L}}}{tab:magnetic-orientation-126,tab:moo-responses-126}
\MOOJointClass{2}{a}{\(G_{a}=\bigl\{\)\(\{E\mathbin{\Vert} E\}\),\allowbreak{} \(\{E\mathbin{\Vert} C_{3}^{+}\}\),\allowbreak{} \(\{E\mathbin{\Vert} C_{3}^{-}\}\),\allowbreak{} \(\{E\mathbin{\Vert} \sigma_{z}\}\),\allowbreak{} \(\{E\mathbin{\Vert} S_{3}^{+}\}\),\allowbreak{} \(\{E\mathbin{\Vert} S_{3}^{-}\}\),\allowbreak{} \(\{\Theta\mathbin{\Vert} C_{2z}\}\),\allowbreak{} \(\{\Theta\mathbin{\Vert} C_{6}^{-}\}\),\allowbreak{} \(\{\Theta\mathbin{\Vert} C_{6}^{+}\}\),\allowbreak{} \(\{\Theta\mathbin{\Vert} I\}\),\allowbreak{} \(\{\Theta\mathbin{\Vert} S_{6}^{-}\}\),\allowbreak{} \(\{\Theta\mathbin{\Vert} S_{6}^{+}\}\)\(\bigr\}\)}{
  \MOOJointRow{\{E\mathbin{\Vert} E\}}{(0,0,1)}{0}{0}{(0,0,0)}{(0,0,0)}
  \MOOJointRow{\{C_{2\perp}\Theta\mathbin{\Vert} E\}}{(0,0,-1)}{0}{0}{(0,0,0)}{(0,0,0)}
}
\MOOJointClass{6}{b}{\(G_{b}=\bigl\{\)\(\{E\mathbin{\Vert} E\}\),\allowbreak{} \(\{\Theta\mathbin{\Vert} I\}\),\allowbreak{} \(\{C_{2\perp}\Theta\mathbin{\Vert} \sigma_{z}\}\),\allowbreak{} \(\{C_{2\perp}\mathbin{\Vert} C_{2z}\}\)\(\bigr\}\)}{
  \MOOJointRow{\{E\mathbin{\Vert} E\}}{(n_{x},n_{y},0)}{0}{B}{(0,0,0)}{(0,0,0)}
  \MOOJointRow{\{E\mathbin{\Vert} C_{3}^{+}\}}{(\frac{-n_{x}-\sqrt{3} n_{y}}{2},\frac{\sqrt{3} n_{x}-n_{y}}{2},0)}{0}{B}{(0,0,0)}{(0,0,0)}
  \MOOJointRow{\{E\mathbin{\Vert} C_{3}^{-}\}}{(\frac{-n_{x}+\sqrt{3} n_{y}}{2},\frac{-\sqrt{3} n_{x}-n_{y}}{2},0)}{0}{B}{(0,0,0)}{(0,0,0)}
  \MOOJointRow{\{E\mathbin{\Vert} \sigma_{z}\}}{(-n_{x},-n_{y},0)}{0}{-B}{(0,0,0)}{(0,0,0)}
  \MOOJointRow{\{E\mathbin{\Vert} S_{3}^{+}\}}{(\frac{n_{x}+\sqrt{3} n_{y}}{2},\frac{-\sqrt{3} n_{x}+n_{y}}{2},0)}{0}{-B}{(0,0,0)}{(0,0,0)}
  \MOOJointRow{\{E\mathbin{\Vert} S_{3}^{-}\}}{(\frac{n_{x}-\sqrt{3} n_{y}}{2},\frac{\sqrt{3} n_{x}+n_{y}}{2},0)}{0}{-B}{(0,0,0)}{(0,0,0)}
}
\MOOJointClass{12}{c}{\(G_{c}=\bigl\{\)\(\{E\mathbin{\Vert} E\}\),\allowbreak{} \(\{\Theta\mathbin{\Vert} I\}\)\(\bigr\}\)}{
  \MOOJointRow{\{E\mathbin{\Vert} E\}}{(n_{x},n_{y},n_{z})}{0}{B}{(0,0,0)}{(0,0,0)}
  \MOOJointRow{\{E\mathbin{\Vert} C_{3}^{+}\}}{(\frac{-n_{x}-\sqrt{3} n_{y}}{2},\frac{\sqrt{3} n_{x}-n_{y}}{2},n_{z})}{0}{B}{(0,0,0)}{(0,0,0)}
  \MOOJointRow{\{E\mathbin{\Vert} C_{3}^{-}\}}{(\frac{-n_{x}+\sqrt{3} n_{y}}{2},\frac{-\sqrt{3} n_{x}-n_{y}}{2},n_{z})}{0}{B}{(0,0,0)}{(0,0,0)}
  \MOOJointRow{\{E\mathbin{\Vert} \sigma_{z}\}}{(-n_{x},-n_{y},n_{z})}{0}{-B}{(0,0,0)}{(0,0,0)}
  \MOOJointRow{\{E\mathbin{\Vert} S_{3}^{+}\}}{(\frac{n_{x}+\sqrt{3} n_{y}}{2},\frac{-\sqrt{3} n_{x}+n_{y}}{2},n_{z})}{0}{-B}{(0,0,0)}{(0,0,0)}
  \MOOJointRow{\{E\mathbin{\Vert} S_{3}^{-}\}}{(\frac{n_{x}-\sqrt{3} n_{y}}{2},\frac{\sqrt{3} n_{x}+n_{y}}{2},n_{z})}{0}{-B}{(0,0,0)}{(0,0,0)}
  \MOOJointRow{\{C_{2\perp}\Theta\mathbin{\Vert} E\}}{(-n_{x},-n_{y},-n_{z})}{0}{-B}{(0,0,0)}{(0,0,0)}
  \MOOJointRow{\{C_{2\perp}\Theta\mathbin{\Vert} C_{3}^{+}\}}{(\frac{n_{x}+\sqrt{3} n_{y}}{2},\frac{-\sqrt{3} n_{x}+n_{y}}{2},-n_{z})}{0}{-B}{(0,0,0)}{(0,0,0)}
  \MOOJointRow{\{C_{2\perp}\Theta\mathbin{\Vert} C_{3}^{-}\}}{(\frac{n_{x}-\sqrt{3} n_{y}}{2},\frac{\sqrt{3} n_{x}+n_{y}}{2},-n_{z})}{0}{-B}{(0,0,0)}{(0,0,0)}
  \MOOJointRow{\{C_{2\perp}\Theta\mathbin{\Vert} \sigma_{z}\}}{(n_{x},n_{y},-n_{z})}{0}{B}{(0,0,0)}{(0,0,0)}
  \MOOJointRow{\{C_{2\perp}\Theta\mathbin{\Vert} S_{3}^{+}\}}{(\frac{-n_{x}-\sqrt{3} n_{y}}{2},\frac{\sqrt{3} n_{x}-n_{y}}{2},-n_{z})}{0}{B}{(0,0,0)}{(0,0,0)}
  \MOOJointRow{\{C_{2\perp}\Theta\mathbin{\Vert} S_{3}^{-}\}}{(\frac{-n_{x}+\sqrt{3} n_{y}}{2},\frac{-\sqrt{3} n_{x}-n_{y}}{2},-n_{z})}{0}{B}{(0,0,0)}{(0,0,0)}
}
\MOOJointEndTable

\MOOJointTable{Wyckoff MOOs and tensorial forms for \mbox{\texttt{175.1.2.2.L}}, \mbox{\texttt{176.1.2.2.L}}}{tab:magnetic-orientation-127,tab:moo-responses-127}
\MOOJointClass{2}{a}{\(G_{a}=\bigl\{\)\(\{E\mathbin{\Vert} E\}\),\allowbreak{} \(\{E\mathbin{\Vert} C_{3}^{+}\}\),\allowbreak{} \(\{E\mathbin{\Vert} C_{3}^{-}\}\),\allowbreak{} \(\{E\mathbin{\Vert} C_{2z}\}\),\allowbreak{} \(\{E\mathbin{\Vert} C_{6}^{-}\}\),\allowbreak{} \(\{E\mathbin{\Vert} C_{6}^{+}\}\),\allowbreak{} \(\{\Theta\mathbin{\Vert} I\}\),\allowbreak{} \(\{\Theta\mathbin{\Vert} S_{6}^{-}\}\),\allowbreak{} \(\{\Theta\mathbin{\Vert} S_{6}^{+}\}\),\allowbreak{} \(\{\Theta\mathbin{\Vert} \sigma_{z}\}\),\allowbreak{} \(\{\Theta\mathbin{\Vert} S_{3}^{+}\}\),\allowbreak{} \(\{\Theta\mathbin{\Vert} S_{3}^{-}\}\)\(\bigr\}\)}{
  \MOOJointRow{\{E\mathbin{\Vert} E\}}{(0,0,1)}{0}{B}{(0,0,0)}{(0,0,0)}
  \MOOJointRow{\{C_{2\perp}\Theta\mathbin{\Vert} E\}}{(0,0,-1)}{0}{-B}{(0,0,0)}{(0,0,0)}
}
\MOOJointClass{6}{b}{\(G_{b}=\bigl\{\)\(\{E\mathbin{\Vert} E\}\),\allowbreak{} \(\{\Theta\mathbin{\Vert} I\}\),\allowbreak{} \(\{C_{2\perp}\Theta\mathbin{\Vert} C_{2z}\}\),\allowbreak{} \(\{C_{2\perp}\mathbin{\Vert} \sigma_{z}\}\)\(\bigr\}\)}{
  \MOOJointRow{\{E\mathbin{\Vert} E\}}{(n_{x},n_{y},0)}{0}{0}{(0,0,0)}{(0,0,0)}
  \MOOJointRow{\{E\mathbin{\Vert} C_{3}^{+}\}}{(\frac{-n_{x}-\sqrt{3} n_{y}}{2},\frac{\sqrt{3} n_{x}-n_{y}}{2},0)}{0}{0}{(0,0,0)}{(0,0,0)}
  \MOOJointRow{\{E\mathbin{\Vert} C_{3}^{-}\}}{(\frac{-n_{x}+\sqrt{3} n_{y}}{2},\frac{-\sqrt{3} n_{x}-n_{y}}{2},0)}{0}{0}{(0,0,0)}{(0,0,0)}
  \MOOJointRow{\{E\mathbin{\Vert} C_{2z}\}}{(-n_{x},-n_{y},0)}{0}{0}{(0,0,0)}{(0,0,0)}
  \MOOJointRow{\{E\mathbin{\Vert} C_{6}^{-}\}}{(\frac{n_{x}+\sqrt{3} n_{y}}{2},\frac{-\sqrt{3} n_{x}+n_{y}}{2},0)}{0}{0}{(0,0,0)}{(0,0,0)}
  \MOOJointRow{\{E\mathbin{\Vert} C_{6}^{+}\}}{(\frac{n_{x}-\sqrt{3} n_{y}}{2},\frac{\sqrt{3} n_{x}+n_{y}}{2},0)}{0}{0}{(0,0,0)}{(0,0,0)}
}
\MOOJointClass{12}{c}{\(G_{c}=\bigl\{\)\(\{E\mathbin{\Vert} E\}\),\allowbreak{} \(\{\Theta\mathbin{\Vert} I\}\)\(\bigr\}\)}{
  \MOOJointRow{\{E\mathbin{\Vert} E\}}{(n_{x},n_{y},n_{z})}{0}{B}{(0,0,0)}{(0,0,0)}
  \MOOJointRow{\{E\mathbin{\Vert} C_{3}^{+}\}}{(\frac{-n_{x}-\sqrt{3} n_{y}}{2},\frac{\sqrt{3} n_{x}-n_{y}}{2},n_{z})}{0}{B}{(0,0,0)}{(0,0,0)}
  \MOOJointRow{\{E\mathbin{\Vert} C_{3}^{-}\}}{(\frac{-n_{x}+\sqrt{3} n_{y}}{2},\frac{-\sqrt{3} n_{x}-n_{y}}{2},n_{z})}{0}{B}{(0,0,0)}{(0,0,0)}
  \MOOJointRow{\{E\mathbin{\Vert} C_{2z}\}}{(-n_{x},-n_{y},n_{z})}{0}{B}{(0,0,0)}{(0,0,0)}
  \MOOJointRow{\{E\mathbin{\Vert} C_{6}^{-}\}}{(\frac{n_{x}+\sqrt{3} n_{y}}{2},\frac{-\sqrt{3} n_{x}+n_{y}}{2},n_{z})}{0}{B}{(0,0,0)}{(0,0,0)}
  \MOOJointRow{\{E\mathbin{\Vert} C_{6}^{+}\}}{(\frac{n_{x}-\sqrt{3} n_{y}}{2},\frac{\sqrt{3} n_{x}+n_{y}}{2},n_{z})}{0}{B}{(0,0,0)}{(0,0,0)}
  \MOOJointRow{\{C_{2\perp}\Theta\mathbin{\Vert} E\}}{(-n_{x},-n_{y},-n_{z})}{0}{-B}{(0,0,0)}{(0,0,0)}
  \MOOJointRow{\{C_{2\perp}\Theta\mathbin{\Vert} C_{3}^{+}\}}{(\frac{n_{x}+\sqrt{3} n_{y}}{2},\frac{-\sqrt{3} n_{x}+n_{y}}{2},-n_{z})}{0}{-B}{(0,0,0)}{(0,0,0)}
  \MOOJointRow{\{C_{2\perp}\Theta\mathbin{\Vert} C_{3}^{-}\}}{(\frac{n_{x}-\sqrt{3} n_{y}}{2},\frac{\sqrt{3} n_{x}+n_{y}}{2},-n_{z})}{0}{-B}{(0,0,0)}{(0,0,0)}
  \MOOJointRow{\{C_{2\perp}\Theta\mathbin{\Vert} C_{2z}\}}{(n_{x},n_{y},-n_{z})}{0}{-B}{(0,0,0)}{(0,0,0)}
  \MOOJointRow{\{C_{2\perp}\Theta\mathbin{\Vert} C_{6}^{-}\}}{(\frac{-n_{x}-\sqrt{3} n_{y}}{2},\frac{\sqrt{3} n_{x}-n_{y}}{2},-n_{z})}{0}{-B}{(0,0,0)}{(0,0,0)}
  \MOOJointRow{\{C_{2\perp}\Theta\mathbin{\Vert} C_{6}^{+}\}}{(\frac{-n_{x}+\sqrt{3} n_{y}}{2},\frac{-\sqrt{3} n_{x}-n_{y}}{2},-n_{z})}{0}{-B}{(0,0,0)}{(0,0,0)}
}
\MOOJointEndTable

\MOOJointTable{Wyckoff MOOs and tensorial forms for \mbox{\texttt{175.1.2.3.L}}, \mbox{\texttt{176.1.2.3.L}}}{tab:magnetic-orientation-128,tab:moo-responses-128}
\MOOJointClass{2}{a}{\(G_{a}=\bigl\{\)\(\{E\mathbin{\Vert} E\}\),\allowbreak{} \(\{E\mathbin{\Vert} C_{3}^{+}\}\),\allowbreak{} \(\{E\mathbin{\Vert} C_{3}^{-}\}\),\allowbreak{} \(\{E\mathbin{\Vert} I\}\),\allowbreak{} \(\{E\mathbin{\Vert} S_{6}^{-}\}\),\allowbreak{} \(\{E\mathbin{\Vert} S_{6}^{+}\}\),\allowbreak{} \(\{\Theta\mathbin{\Vert} C_{2z}\}\),\allowbreak{} \(\{\Theta\mathbin{\Vert} C_{6}^{-}\}\),\allowbreak{} \(\{\Theta\mathbin{\Vert} C_{6}^{+}\}\),\allowbreak{} \(\{\Theta\mathbin{\Vert} \sigma_{z}\}\),\allowbreak{} \(\{\Theta\mathbin{\Vert} S_{3}^{+}\}\),\allowbreak{} \(\{\Theta\mathbin{\Vert} S_{3}^{-}\}\)\(\bigr\}\)}{
  \MOOJointRow{\{E\mathbin{\Vert} E\}}{(0,0,1)}{0}{0}{(0,0,0)}{(0,0,0)}
  \MOOJointRow{\{C_{2\perp}\Theta\mathbin{\Vert} E\}}{(0,0,-1)}{0}{0}{(0,0,0)}{(0,0,0)}
}
\MOOJointClass{6}{b}{\(G_{b}=\bigl\{\)\(\{E\mathbin{\Vert} E\}\),\allowbreak{} \(\{E\mathbin{\Vert} I\}\),\allowbreak{} \(\{C_{2\perp}\mathbin{\Vert} C_{2z}\}\),\allowbreak{} \(\{C_{2\perp}\mathbin{\Vert} \sigma_{z}\}\)\(\bigr\}\)}{
  \MOOJointRow{\{E\mathbin{\Vert} E\}}{(n_{x},n_{y},0)}{0}{0}{(0,0,0)}{(0,0,M_{1})}
  \MOOJointRow{\{E\mathbin{\Vert} C_{3}^{+}\}}{(\frac{-n_{x}-\sqrt{3} n_{y}}{2},\frac{\sqrt{3} n_{x}-n_{y}}{2},0)}{0}{0}{(0,0,0)}{(0,0,M_{1})}
  \MOOJointRow{\{E\mathbin{\Vert} C_{3}^{-}\}}{(\frac{-n_{x}+\sqrt{3} n_{y}}{2},\frac{-\sqrt{3} n_{x}-n_{y}}{2},0)}{0}{0}{(0,0,0)}{(0,0,M_{1})}
  \MOOJointRow{\{\Theta\mathbin{\Vert} C_{2z}\}}{(-n_{x},-n_{y},0)}{0}{0}{(0,0,0)}{(0,0,-M_{1})}
  \MOOJointRow{\{\Theta\mathbin{\Vert} C_{6}^{-}\}}{(\frac{n_{x}+\sqrt{3} n_{y}}{2},\frac{-\sqrt{3} n_{x}+n_{y}}{2},0)}{0}{0}{(0,0,0)}{(0,0,-M_{1})}
  \MOOJointRow{\{\Theta\mathbin{\Vert} C_{6}^{+}\}}{(\frac{n_{x}-\sqrt{3} n_{y}}{2},\frac{\sqrt{3} n_{x}+n_{y}}{2},0)}{0}{0}{(0,0,0)}{(0,0,-M_{1})}
}
\MOOJointClass{12}{c}{\(G_{c}=\bigl\{\)\(\{E\mathbin{\Vert} E\}\),\allowbreak{} \(\{E\mathbin{\Vert} I\}\)\(\bigr\}\)}{
  \MOOJointRow{\{E\mathbin{\Vert} E\}}{(n_{x},n_{y},n_{z})}{0}{0}{(0,0,0)}{(M_{3},M_{2},M_{1})}
  \MOOJointRow{\{E\mathbin{\Vert} C_{3}^{+}\}}{(\frac{-n_{x}-\sqrt{3} n_{y}}{2},\frac{\sqrt{3} n_{x}-n_{y}}{2},n_{z})}{0}{0}{(0,0,0)}{(\frac{-\sqrt{3} M_{2}-M_{3}}{2},\frac{-M_{2}+\sqrt{3} M_{3}}{2},M_{1})}
  \MOOJointRow{\{E\mathbin{\Vert} C_{3}^{-}\}}{(\frac{-n_{x}+\sqrt{3} n_{y}}{2},\frac{-\sqrt{3} n_{x}-n_{y}}{2},n_{z})}{0}{0}{(0,0,0)}{(\frac{\sqrt{3} M_{2}-M_{3}}{2},\frac{-M_{2}-\sqrt{3} M_{3}}{2},M_{1})}
  \MOOJointRow{\{\Theta\mathbin{\Vert} C_{2z}\}}{(-n_{x},-n_{y},n_{z})}{0}{0}{(0,0,0)}{(M_{3},M_{2},-M_{1})}
  \MOOJointRow{\{\Theta\mathbin{\Vert} C_{6}^{-}\}}{(\frac{n_{x}+\sqrt{3} n_{y}}{2},\frac{-\sqrt{3} n_{x}+n_{y}}{2},n_{z})}{0}{0}{(0,0,0)}{(\frac{-\sqrt{3} M_{2}-M_{3}}{2},\frac{-M_{2}+\sqrt{3} M_{3}}{2},-M_{1})}
  \MOOJointRow{\{\Theta\mathbin{\Vert} C_{6}^{+}\}}{(\frac{n_{x}-\sqrt{3} n_{y}}{2},\frac{\sqrt{3} n_{x}+n_{y}}{2},n_{z})}{0}{0}{(0,0,0)}{(\frac{\sqrt{3} M_{2}-M_{3}}{2},\frac{-M_{2}-\sqrt{3} M_{3}}{2},-M_{1})}
  \MOOJointRow{\{C_{2\perp}\Theta\mathbin{\Vert} E\}}{(-n_{x},-n_{y},-n_{z})}{0}{0}{(0,0,0)}{(-M_{3},-M_{2},-M_{1})}
  \MOOJointRow{\{C_{2\perp}\Theta\mathbin{\Vert} C_{3}^{+}\}}{(\frac{n_{x}+\sqrt{3} n_{y}}{2},\frac{-\sqrt{3} n_{x}+n_{y}}{2},-n_{z})}{0}{0}{(0,0,0)}{(\frac{\sqrt{3} M_{2}+M_{3}}{2},\frac{M_{2}-\sqrt{3} M_{3}}{2},-M_{1})}
  \MOOJointRow{\{C_{2\perp}\Theta\mathbin{\Vert} C_{3}^{-}\}}{(\frac{n_{x}-\sqrt{3} n_{y}}{2},\frac{\sqrt{3} n_{x}+n_{y}}{2},-n_{z})}{0}{0}{(0,0,0)}{(\frac{-\sqrt{3} M_{2}+M_{3}}{2},\frac{M_{2}+\sqrt{3} M_{3}}{2},-M_{1})}
  \MOOJointRow{\{C_{2\perp}\mathbin{\Vert} C_{2z}\}}{(n_{x},n_{y},-n_{z})}{0}{0}{(0,0,0)}{(-M_{3},-M_{2},M_{1})}
  \MOOJointRow{\{C_{2\perp}\mathbin{\Vert} C_{6}^{-}\}}{(\frac{-n_{x}-\sqrt{3} n_{y}}{2},\frac{\sqrt{3} n_{x}-n_{y}}{2},-n_{z})}{0}{0}{(0,0,0)}{(\frac{\sqrt{3} M_{2}+M_{3}}{2},\frac{M_{2}-\sqrt{3} M_{3}}{2},M_{1})}
  \MOOJointRow{\{C_{2\perp}\mathbin{\Vert} C_{6}^{+}\}}{(\frac{-n_{x}+\sqrt{3} n_{y}}{2},\frac{-\sqrt{3} n_{x}-n_{y}}{2},-n_{z})}{0}{0}{(0,0,0)}{(\frac{-\sqrt{3} M_{2}+M_{3}}{2},\frac{M_{2}+\sqrt{3} M_{3}}{2},M_{1})}
}
\MOOJointEndTable

\MOOJointTable{Wyckoff MOOs and tensorial forms for \mbox{\texttt{175.2.1.1.L}}, \mbox{\texttt{175.2.1.2.L}}}{tab:magnetic-orientation-129,tab:moo-responses-129}
\MOOJointClass{2}{a}{\(G_{a}=\bigl\{\)\(\{E\mathbin{\Vert} E\}\),\allowbreak{} \(\{E\mathbin{\Vert} C_{3}^{+}\}\),\allowbreak{} \(\{E\mathbin{\Vert} C_{3}^{-}\}\),\allowbreak{} \(\{E\mathbin{\Vert} C_{2z}\}\),\allowbreak{} \(\{E\mathbin{\Vert} C_{6}^{-}\}\),\allowbreak{} \(\{E\mathbin{\Vert} C_{6}^{+}\}\),\allowbreak{} \(\{E\mathbin{\Vert} I\}\),\allowbreak{} \(\{E\mathbin{\Vert} S_{6}^{-}\}\),\allowbreak{} \(\{E\mathbin{\Vert} S_{6}^{+}\}\),\allowbreak{} \(\{E\mathbin{\Vert} \sigma_{z}\}\),\allowbreak{} \(\{E\mathbin{\Vert} S_{3}^{+}\}\),\allowbreak{} \(\{E\mathbin{\Vert} S_{3}^{-}\}\),\allowbreak{} \(\{\Theta\mathbin{\Vert} E\}\),\allowbreak{} \(\{\Theta\mathbin{\Vert} C_{3}^{+}\}\),\allowbreak{} \(\{\Theta\mathbin{\Vert} C_{3}^{-}\}\),\allowbreak{} \(\{\Theta\mathbin{\Vert} C_{2z}\}\),\allowbreak{} \(\{\Theta\mathbin{\Vert} C_{6}^{-}\}\),\allowbreak{} \(\{\Theta\mathbin{\Vert} C_{6}^{+}\}\),\allowbreak{} \(\{\Theta\mathbin{\Vert} I\}\),\allowbreak{} \(\{\Theta\mathbin{\Vert} S_{6}^{-}\}\),\allowbreak{} \(\{\Theta\mathbin{\Vert} S_{6}^{+}\}\),\allowbreak{} \(\{\Theta\mathbin{\Vert} \sigma_{z}\}\),\allowbreak{} \(\{\Theta\mathbin{\Vert} S_{3}^{+}\}\),\allowbreak{} \(\{\Theta\mathbin{\Vert} S_{3}^{-}\}\)\(\bigr\}\)}{
  \MOOJointRow{\{E\mathbin{\Vert} E\}}{(0,0,1)}{0}{0}{(0,0,0)}{(0,0,0)}
  \MOOJointRow{\{C_{2\perp}\Theta\mathbin{\Vert} E\}}{(0,0,-1)}{0}{0}{(0,0,0)}{(0,0,0)}
}
\MOOJointClass{6}{b}{\(G_{b}=\bigl\{\)\(\{E\mathbin{\Vert} E\}\),\allowbreak{} \(\{E\mathbin{\Vert} I\}\),\allowbreak{} \(\{\Theta\mathbin{\Vert} E\}\),\allowbreak{} \(\{\Theta\mathbin{\Vert} I\}\),\allowbreak{} \(\{C_{2\perp}\Theta\mathbin{\Vert} C_{2z}\}\),\allowbreak{} \(\{C_{2\perp}\Theta\mathbin{\Vert} \sigma_{z}\}\),\allowbreak{} \(\{C_{2\perp}\mathbin{\Vert} C_{2z}\}\),\allowbreak{} \(\{C_{2\perp}\mathbin{\Vert} \sigma_{z}\}\)\(\bigr\}\)}{
  \MOOJointRow{\{E\mathbin{\Vert} E\}}{(n_{x},n_{y},0)}{0}{0}{(0,0,0)}{(0,0,0)}
  \MOOJointRow{\{E\mathbin{\Vert} C_{3}^{+}\}}{(\frac{-n_{x}-\sqrt{3} n_{y}}{2},\frac{\sqrt{3} n_{x}-n_{y}}{2},0)}{0}{0}{(0,0,0)}{(0,0,0)}
  \MOOJointRow{\{E\mathbin{\Vert} C_{3}^{-}\}}{(\frac{-n_{x}+\sqrt{3} n_{y}}{2},\frac{-\sqrt{3} n_{x}-n_{y}}{2},0)}{0}{0}{(0,0,0)}{(0,0,0)}
  \MOOJointRow{\{E\mathbin{\Vert} C_{2z}\}}{(-n_{x},-n_{y},0)}{0}{0}{(0,0,0)}{(0,0,0)}
  \MOOJointRow{\{E\mathbin{\Vert} C_{6}^{-}\}}{(\frac{n_{x}+\sqrt{3} n_{y}}{2},\frac{-\sqrt{3} n_{x}+n_{y}}{2},0)}{0}{0}{(0,0,0)}{(0,0,0)}
  \MOOJointRow{\{E\mathbin{\Vert} C_{6}^{+}\}}{(\frac{n_{x}-\sqrt{3} n_{y}}{2},\frac{\sqrt{3} n_{x}+n_{y}}{2},0)}{0}{0}{(0,0,0)}{(0,0,0)}
}
\MOOJointClass{12}{c}{\(G_{c}=\bigl\{\)\(\{E\mathbin{\Vert} E\}\),\allowbreak{} \(\{E\mathbin{\Vert} I\}\),\allowbreak{} \(\{\Theta\mathbin{\Vert} E\}\),\allowbreak{} \(\{\Theta\mathbin{\Vert} I\}\)\(\bigr\}\)}{
  \MOOJointRow{\{E\mathbin{\Vert} E\}}{(n_{x},n_{y},n_{z})}{0}{0}{(0,0,0)}{(0,0,0)}
  \MOOJointRow{\{E\mathbin{\Vert} C_{3}^{+}\}}{(\frac{-n_{x}-\sqrt{3} n_{y}}{2},\frac{\sqrt{3} n_{x}-n_{y}}{2},n_{z})}{0}{0}{(0,0,0)}{(0,0,0)}
  \MOOJointRow{\{E\mathbin{\Vert} C_{3}^{-}\}}{(\frac{-n_{x}+\sqrt{3} n_{y}}{2},\frac{-\sqrt{3} n_{x}-n_{y}}{2},n_{z})}{0}{0}{(0,0,0)}{(0,0,0)}
  \MOOJointRow{\{E\mathbin{\Vert} C_{2z}\}}{(-n_{x},-n_{y},n_{z})}{0}{0}{(0,0,0)}{(0,0,0)}
  \MOOJointRow{\{E\mathbin{\Vert} C_{6}^{-}\}}{(\frac{n_{x}+\sqrt{3} n_{y}}{2},\frac{-\sqrt{3} n_{x}+n_{y}}{2},n_{z})}{0}{0}{(0,0,0)}{(0,0,0)}
  \MOOJointRow{\{E\mathbin{\Vert} C_{6}^{+}\}}{(\frac{n_{x}-\sqrt{3} n_{y}}{2},\frac{\sqrt{3} n_{x}+n_{y}}{2},n_{z})}{0}{0}{(0,0,0)}{(0,0,0)}
  \MOOJointRow{\{C_{2\perp}\Theta\mathbin{\Vert} E\}}{(-n_{x},-n_{y},-n_{z})}{0}{0}{(0,0,0)}{(0,0,0)}
  \MOOJointRow{\{C_{2\perp}\Theta\mathbin{\Vert} C_{3}^{+}\}}{(\frac{n_{x}+\sqrt{3} n_{y}}{2},\frac{-\sqrt{3} n_{x}+n_{y}}{2},-n_{z})}{0}{0}{(0,0,0)}{(0,0,0)}
  \MOOJointRow{\{C_{2\perp}\Theta\mathbin{\Vert} C_{3}^{-}\}}{(\frac{n_{x}-\sqrt{3} n_{y}}{2},\frac{\sqrt{3} n_{x}+n_{y}}{2},-n_{z})}{0}{0}{(0,0,0)}{(0,0,0)}
  \MOOJointRow{\{C_{2\perp}\Theta\mathbin{\Vert} C_{2z}\}}{(n_{x},n_{y},-n_{z})}{0}{0}{(0,0,0)}{(0,0,0)}
  \MOOJointRow{\{C_{2\perp}\Theta\mathbin{\Vert} C_{6}^{-}\}}{(\frac{-n_{x}-\sqrt{3} n_{y}}{2},\frac{\sqrt{3} n_{x}-n_{y}}{2},-n_{z})}{0}{0}{(0,0,0)}{(0,0,0)}
  \MOOJointRow{\{C_{2\perp}\Theta\mathbin{\Vert} C_{6}^{+}\}}{(\frac{-n_{x}+\sqrt{3} n_{y}}{2},\frac{-\sqrt{3} n_{x}-n_{y}}{2},-n_{z})}{0}{0}{(0,0,0)}{(0,0,0)}
}
\MOOJointEndTable

\MOOJointTable{Wyckoff MOOs and tensorial forms for \mbox{\texttt{177.1.1.1.L}}, \mbox{\texttt{178.1.1.1.L}}, \mbox{\texttt{179.1.1.1.L}}, \mbox{\texttt{180.1.1.1.L}}, \mbox{\texttt{181.1.1.1.L}}, \mbox{\texttt{182.1.1.1.L}}}{tab:magnetic-orientation-130,tab:moo-responses-130}
\MOOJointClass{2}{a}{\(G_{a}=\bigl\{\)\(\{E\mathbin{\Vert} E\}\),\allowbreak{} \(\{E\mathbin{\Vert} C_{3}^{+}\}\),\allowbreak{} \(\{E\mathbin{\Vert} C_{3}^{-}\}\),\allowbreak{} \(\{E\mathbin{\Vert} C_{2z}\}\),\allowbreak{} \(\{E\mathbin{\Vert} C_{6}^{-}\}\),\allowbreak{} \(\{E\mathbin{\Vert} C_{6}^{+}\}\),\allowbreak{} \(\{C_{2\perp}\Theta\mathbin{\Vert} C_{23}^{''}\}\),\allowbreak{} \(\{C_{2\perp}\Theta\mathbin{\Vert} C_{2y}\}\),\allowbreak{} \(\{C_{2\perp}\Theta\mathbin{\Vert} C_{22}^{''}\}\),\allowbreak{} \(\{C_{2\perp}\Theta\mathbin{\Vert} C_{23}^{'}\}\),\allowbreak{} \(\{C_{2\perp}\Theta\mathbin{\Vert} C_{2x}\}\),\allowbreak{} \(\{C_{2\perp}\Theta\mathbin{\Vert} C_{22}^{'}\}\)\(\bigr\}\)}{
  \MOOJointRow{\{E\mathbin{\Vert} E\}}{(0,0,1)}{A}{0}{(0,0,0)}{(0,0,M_{1})}
  \MOOJointRow{\{E\mathbin{\Vert} C_{23}^{''}\}}{(0,0,-1)}{A}{0}{(0,0,0)}{(0,0,-M_{1})}
}
\MOOJointClass{6}{b}{\(G_{b}=\bigl\{\)\(\{E\mathbin{\Vert} E\}\),\allowbreak{} \(\{E\mathbin{\Vert} C_{23}^{''}\}\),\allowbreak{} \(\{C_{2\perp}\Theta\mathbin{\Vert} C_{2z}\}\),\allowbreak{} \(\{C_{2\perp}\Theta\mathbin{\Vert} C_{23}^{'}\}\)\(\bigr\}\)}{
  \MOOJointRow{\{E\mathbin{\Vert} E\}}{(\sqrt{3},-1,0)}{A}{0}{(0,0,0)}{(-\sqrt{3} M_{1},M_{1},0)}
  \MOOJointRow{\{E\mathbin{\Vert} C_{3}^{+}\}}{(0,2,0)}{A}{0}{(0,0,0)}{(0,-2 M_{1},0)}
  \MOOJointRow{\{E\mathbin{\Vert} C_{3}^{-}\}}{(-\sqrt{3},-1,0)}{A}{0}{(0,0,0)}{(\sqrt{3} M_{1},M_{1},0)}
  \MOOJointRow{\{E\mathbin{\Vert} C_{2z}\}}{(-\sqrt{3},1,0)}{A}{0}{(0,0,0)}{(\sqrt{3} M_{1},-M_{1},0)}
  \MOOJointRow{\{E\mathbin{\Vert} C_{6}^{-}\}}{(0,-2,0)}{A}{0}{(0,0,0)}{(0,2 M_{1},0)}
  \MOOJointRow{\{E\mathbin{\Vert} C_{6}^{+}\}}{(\sqrt{3},1,0)}{A}{0}{(0,0,0)}{(-\sqrt{3} M_{1},-M_{1},0)}
}
\MOOJointClass{6}{c}{\(G_{c}=\bigl\{\)\(\{E\mathbin{\Vert} E\}\),\allowbreak{} \(\{E\mathbin{\Vert} C_{23}^{'}\}\),\allowbreak{} \(\{C_{2\perp}\Theta\mathbin{\Vert} C_{2z}\}\),\allowbreak{} \(\{C_{2\perp}\Theta\mathbin{\Vert} C_{23}^{''}\}\)\(\bigr\}\)}{
  \MOOJointRow{\{E\mathbin{\Vert} E\}}{(1,\sqrt{3},0)}{A}{0}{(0,0,0)}{(\frac{M_{1}}{\sqrt{3}},M_{1},0)}
  \MOOJointRow{\{E\mathbin{\Vert} C_{3}^{+}\}}{(-2,0,0)}{A}{0}{(0,0,0)}{(\frac{-2 M_{1}}{\sqrt{3}},0,0)}
  \MOOJointRow{\{E\mathbin{\Vert} C_{3}^{-}\}}{(1,-\sqrt{3},0)}{A}{0}{(0,0,0)}{(\frac{M_{1}}{\sqrt{3}},-M_{1},0)}
  \MOOJointRow{\{E\mathbin{\Vert} C_{2z}\}}{(-1,-\sqrt{3},0)}{A}{0}{(0,0,0)}{(-\frac{M_{1}}{\sqrt{3}},-M_{1},0)}
  \MOOJointRow{\{E\mathbin{\Vert} C_{6}^{-}\}}{(2,0,0)}{A}{0}{(0,0,0)}{(\frac{2 M_{1}}{\sqrt{3}},0,0)}
  \MOOJointRow{\{E\mathbin{\Vert} C_{6}^{+}\}}{(-1,\sqrt{3},0)}{A}{0}{(0,0,0)}{(-\frac{M_{1}}{\sqrt{3}},M_{1},0)}
}
\MOOJointClass{12}{d}{\(G_{d}=\bigl\{\)\(\{E\mathbin{\Vert} E\}\),\allowbreak{} \(\{C_{2\perp}\Theta\mathbin{\Vert} C_{2z}\}\)\(\bigr\}\)}{
  \MOOJointRow{\{E\mathbin{\Vert} E\}}{(n_{x},n_{y},0)}{A}{0}{(0,0,P_{1})}{(M_{2},M_{1},0)}
  \MOOJointRow{\{E\mathbin{\Vert} C_{3}^{+}\}}{(\frac{-n_{x}-\sqrt{3} n_{y}}{2},\frac{\sqrt{3} n_{x}-n_{y}}{2},0)}{A}{0}{(0,0,P_{1})}{(\frac{-\sqrt{3} M_{1}-M_{2}}{2},\frac{-M_{1}+\sqrt{3} M_{2}}{2},0)}
  \MOOJointRow{\{E\mathbin{\Vert} C_{3}^{-}\}}{(\frac{-n_{x}+\sqrt{3} n_{y}}{2},\frac{-\sqrt{3} n_{x}-n_{y}}{2},0)}{A}{0}{(0,0,P_{1})}{(\frac{\sqrt{3} M_{1}-M_{2}}{2},\frac{-M_{1}-\sqrt{3} M_{2}}{2},0)}
  \MOOJointRow{\{E\mathbin{\Vert} C_{2z}\}}{(-n_{x},-n_{y},0)}{A}{0}{(0,0,P_{1})}{(-M_{2},-M_{1},0)}
  \MOOJointRow{\{E\mathbin{\Vert} C_{6}^{-}\}}{(\frac{n_{x}+\sqrt{3} n_{y}}{2},\frac{-\sqrt{3} n_{x}+n_{y}}{2},0)}{A}{0}{(0,0,P_{1})}{(\frac{\sqrt{3} M_{1}+M_{2}}{2},\frac{M_{1}-\sqrt{3} M_{2}}{2},0)}
  \MOOJointRow{\{E\mathbin{\Vert} C_{6}^{+}\}}{(\frac{n_{x}-\sqrt{3} n_{y}}{2},\frac{\sqrt{3} n_{x}+n_{y}}{2},0)}{A}{0}{(0,0,P_{1})}{(\frac{-\sqrt{3} M_{1}+M_{2}}{2},\frac{M_{1}+\sqrt{3} M_{2}}{2},0)}
  \MOOJointRow{\{E\mathbin{\Vert} C_{23}^{''}\}}{(\frac{n_{x}-\sqrt{3} n_{y}}{2},\frac{-\sqrt{3} n_{x}-n_{y}}{2},0)}{A}{0}{(0,0,-P_{1})}{(\frac{-\sqrt{3} M_{1}+M_{2}}{2},\frac{-M_{1}-\sqrt{3} M_{2}}{2},0)}
  \MOOJointRow{\{E\mathbin{\Vert} C_{2y}\}}{(-n_{x},n_{y},0)}{A}{0}{(0,0,-P_{1})}{(-M_{2},M_{1},0)}
  \MOOJointRow{\{E\mathbin{\Vert} C_{22}^{''}\}}{(\frac{n_{x}+\sqrt{3} n_{y}}{2},\frac{\sqrt{3} n_{x}-n_{y}}{2},0)}{A}{0}{(0,0,-P_{1})}{(\frac{\sqrt{3} M_{1}+M_{2}}{2},\frac{-M_{1}+\sqrt{3} M_{2}}{2},0)}
  \MOOJointRow{\{E\mathbin{\Vert} C_{23}^{'}\}}{(\frac{-n_{x}+\sqrt{3} n_{y}}{2},\frac{\sqrt{3} n_{x}+n_{y}}{2},0)}{A}{0}{(0,0,-P_{1})}{(\frac{\sqrt{3} M_{1}-M_{2}}{2},\frac{M_{1}+\sqrt{3} M_{2}}{2},0)}
  \MOOJointRow{\{E\mathbin{\Vert} C_{2x}\}}{(n_{x},-n_{y},0)}{A}{0}{(0,0,-P_{1})}{(M_{2},-M_{1},0)}
  \MOOJointRow{\{E\mathbin{\Vert} C_{22}^{'}\}}{(\frac{-n_{x}-\sqrt{3} n_{y}}{2},\frac{-\sqrt{3} n_{x}+n_{y}}{2},0)}{A}{0}{(0,0,-P_{1})}{(\frac{-\sqrt{3} M_{1}-M_{2}}{2},\frac{M_{1}-\sqrt{3} M_{2}}{2},0)}
}
\MOOJointClass{12}{e}{\(G_{e}=\bigl\{\)\(\{E\mathbin{\Vert} E\}\),\allowbreak{} \(\{C_{2\perp}\Theta\mathbin{\Vert} C_{23}^{''}\}\)\(\bigr\}\)}{
  \MOOJointRow{\{E\mathbin{\Vert} E\}}{(n_{x},\sqrt{3} n_{x},n_{z})}{A}{0}{(-\sqrt{3} P_{1},P_{1},0)}{(\frac{M_{2}}{\sqrt{3}},M_{2},M_{1})}
  \MOOJointRow{\{E\mathbin{\Vert} C_{3}^{+}\}}{(-2 n_{x},0,n_{z})}{A}{0}{(0,-2 P_{1},0)}{(\frac{-2 M_{2}}{\sqrt{3}},0,M_{1})}
  \MOOJointRow{\{E\mathbin{\Vert} C_{3}^{-}\}}{(n_{x},-\sqrt{3} n_{x},n_{z})}{A}{0}{(\sqrt{3} P_{1},P_{1},0)}{(\frac{M_{2}}{\sqrt{3}},-M_{2},M_{1})}
  \MOOJointRow{\{E\mathbin{\Vert} C_{2z}\}}{(-n_{x},-\sqrt{3} n_{x},n_{z})}{A}{0}{(\sqrt{3} P_{1},-P_{1},0)}{(-\frac{M_{2}}{\sqrt{3}},-M_{2},M_{1})}
  \MOOJointRow{\{E\mathbin{\Vert} C_{6}^{-}\}}{(2 n_{x},0,n_{z})}{A}{0}{(0,2 P_{1},0)}{(\frac{2 M_{2}}{\sqrt{3}},0,M_{1})}
  \MOOJointRow{\{E\mathbin{\Vert} C_{6}^{+}\}}{(-n_{x},\sqrt{3} n_{x},n_{z})}{A}{0}{(-\sqrt{3} P_{1},-P_{1},0)}{(-\frac{M_{2}}{\sqrt{3}},M_{2},M_{1})}
  \MOOJointRow{\{E\mathbin{\Vert} C_{23}^{''}\}}{(-n_{x},-\sqrt{3} n_{x},-n_{z})}{A}{0}{(-\sqrt{3} P_{1},P_{1},0)}{(-\frac{M_{2}}{\sqrt{3}},-M_{2},-M_{1})}
  \MOOJointRow{\{E\mathbin{\Vert} C_{2y}\}}{(-n_{x},\sqrt{3} n_{x},-n_{z})}{A}{0}{(\sqrt{3} P_{1},P_{1},0)}{(-\frac{M_{2}}{\sqrt{3}},M_{2},-M_{1})}
  \MOOJointRow{\{E\mathbin{\Vert} C_{22}^{''}\}}{(2 n_{x},0,-n_{z})}{A}{0}{(0,-2 P_{1},0)}{(\frac{2 M_{2}}{\sqrt{3}},0,-M_{1})}
  \MOOJointRow{\{E\mathbin{\Vert} C_{23}^{'}\}}{(n_{x},\sqrt{3} n_{x},-n_{z})}{A}{0}{(\sqrt{3} P_{1},-P_{1},0)}{(\frac{M_{2}}{\sqrt{3}},M_{2},-M_{1})}
  \MOOJointRow{\{E\mathbin{\Vert} C_{2x}\}}{(n_{x},-\sqrt{3} n_{x},-n_{z})}{A}{0}{(-\sqrt{3} P_{1},-P_{1},0)}{(\frac{M_{2}}{\sqrt{3}},-M_{2},-M_{1})}
  \MOOJointRow{\{E\mathbin{\Vert} C_{22}^{'}\}}{(-2 n_{x},0,-n_{z})}{A}{0}{(0,2 P_{1},0)}{(\frac{-2 M_{2}}{\sqrt{3}},0,-M_{1})}
}
\MOOJointClass{12}{f}{\(G_{f}=\bigl\{\)\(\{E\mathbin{\Vert} E\}\),\allowbreak{} \(\{C_{2\perp}\Theta\mathbin{\Vert} C_{23}^{'}\}\)\(\bigr\}\)}{
  \MOOJointRow{\{E\mathbin{\Vert} E\}}{(\sqrt{3} n_{x},-n_{x},n_{z})}{A}{0}{(\frac{P_{1}}{\sqrt{3}},P_{1},0)}{(-\sqrt{3} M_{2},M_{2},M_{1})}
  \MOOJointRow{\{E\mathbin{\Vert} C_{3}^{+}\}}{(0,2 n_{x},n_{z})}{A}{0}{(\frac{-2 P_{1}}{\sqrt{3}},0,0)}{(0,-2 M_{2},M_{1})}
  \MOOJointRow{\{E\mathbin{\Vert} C_{3}^{-}\}}{(-\sqrt{3} n_{x},-n_{x},n_{z})}{A}{0}{(\frac{P_{1}}{\sqrt{3}},-P_{1},0)}{(\sqrt{3} M_{2},M_{2},M_{1})}
  \MOOJointRow{\{E\mathbin{\Vert} C_{2z}\}}{(-\sqrt{3} n_{x},n_{x},n_{z})}{A}{0}{(-\frac{P_{1}}{\sqrt{3}},-P_{1},0)}{(\sqrt{3} M_{2},-M_{2},M_{1})}
  \MOOJointRow{\{E\mathbin{\Vert} C_{6}^{-}\}}{(0,-2 n_{x},n_{z})}{A}{0}{(\frac{2 P_{1}}{\sqrt{3}},0,0)}{(0,2 M_{2},M_{1})}
  \MOOJointRow{\{E\mathbin{\Vert} C_{6}^{+}\}}{(\sqrt{3} n_{x},n_{x},n_{z})}{A}{0}{(-\frac{P_{1}}{\sqrt{3}},P_{1},0)}{(-\sqrt{3} M_{2},-M_{2},M_{1})}
  \MOOJointRow{\{E\mathbin{\Vert} C_{23}^{''}\}}{(\sqrt{3} n_{x},-n_{x},-n_{z})}{A}{0}{(-\frac{P_{1}}{\sqrt{3}},-P_{1},0)}{(-\sqrt{3} M_{2},M_{2},-M_{1})}
  \MOOJointRow{\{E\mathbin{\Vert} C_{2y}\}}{(-\sqrt{3} n_{x},-n_{x},-n_{z})}{A}{0}{(-\frac{P_{1}}{\sqrt{3}},P_{1},0)}{(\sqrt{3} M_{2},M_{2},-M_{1})}
  \MOOJointRow{\{E\mathbin{\Vert} C_{22}^{''}\}}{(0,2 n_{x},-n_{z})}{A}{0}{(\frac{2 P_{1}}{\sqrt{3}},0,0)}{(0,-2 M_{2},-M_{1})}
  \MOOJointRow{\{E\mathbin{\Vert} C_{23}^{'}\}}{(-\sqrt{3} n_{x},n_{x},-n_{z})}{A}{0}{(\frac{P_{1}}{\sqrt{3}},P_{1},0)}{(\sqrt{3} M_{2},-M_{2},-M_{1})}
  \MOOJointRow{\{E\mathbin{\Vert} C_{2x}\}}{(\sqrt{3} n_{x},n_{x},-n_{z})}{A}{0}{(\frac{P_{1}}{\sqrt{3}},-P_{1},0)}{(-\sqrt{3} M_{2},-M_{2},-M_{1})}
  \MOOJointRow{\{E\mathbin{\Vert} C_{22}^{'}\}}{(0,-2 n_{x},-n_{z})}{A}{0}{(\frac{-2 P_{1}}{\sqrt{3}},0,0)}{(0,2 M_{2},-M_{1})}
}
\MOOJointClass{24}{g}{\(G_{g}=\bigl\{\)\(\{E\mathbin{\Vert} E\}\)\(\bigr\}\)}{
  \MOOJointRow{\{E\mathbin{\Vert} E\}}{(n_{x},n_{y},n_{z})}{A}{B}{(P_{3},P_{2},P_{1})}{(M_{3},M_{2},M_{1})}
  \MOOJointRow{\{E\mathbin{\Vert} C_{3}^{+}\}}{(\frac{-n_{x}-\sqrt{3} n_{y}}{2},\frac{\sqrt{3} n_{x}-n_{y}}{2},n_{z})}{A}{B}{(\frac{-\sqrt{3} P_{2}-P_{3}}{2},\frac{-P_{2}+\sqrt{3} P_{3}}{2},P_{1})}{(\frac{-\sqrt{3} M_{2}-M_{3}}{2},\frac{-M_{2}+\sqrt{3} M_{3}}{2},M_{1})}
  \MOOJointRow{\{E\mathbin{\Vert} C_{3}^{-}\}}{(\frac{-n_{x}+\sqrt{3} n_{y}}{2},\frac{-\sqrt{3} n_{x}-n_{y}}{2},n_{z})}{A}{B}{(\frac{\sqrt{3} P_{2}-P_{3}}{2},\frac{-P_{2}-\sqrt{3} P_{3}}{2},P_{1})}{(\frac{\sqrt{3} M_{2}-M_{3}}{2},\frac{-M_{2}-\sqrt{3} M_{3}}{2},M_{1})}
  \MOOJointRow{\{E\mathbin{\Vert} C_{2z}\}}{(-n_{x},-n_{y},n_{z})}{A}{B}{(-P_{3},-P_{2},P_{1})}{(-M_{3},-M_{2},M_{1})}
  \MOOJointRow{\{E\mathbin{\Vert} C_{6}^{-}\}}{(\frac{n_{x}+\sqrt{3} n_{y}}{2},\frac{-\sqrt{3} n_{x}+n_{y}}{2},n_{z})}{A}{B}{(\frac{\sqrt{3} P_{2}+P_{3}}{2},\frac{P_{2}-\sqrt{3} P_{3}}{2},P_{1})}{(\frac{\sqrt{3} M_{2}+M_{3}}{2},\frac{M_{2}-\sqrt{3} M_{3}}{2},M_{1})}
  \MOOJointRow{\{E\mathbin{\Vert} C_{6}^{+}\}}{(\frac{n_{x}-\sqrt{3} n_{y}}{2},\frac{\sqrt{3} n_{x}+n_{y}}{2},n_{z})}{A}{B}{(\frac{-\sqrt{3} P_{2}+P_{3}}{2},\frac{P_{2}+\sqrt{3} P_{3}}{2},P_{1})}{(\frac{-\sqrt{3} M_{2}+M_{3}}{2},\frac{M_{2}+\sqrt{3} M_{3}}{2},M_{1})}
  \MOOJointRow{\{E\mathbin{\Vert} C_{23}^{''}\}}{(\frac{n_{x}-\sqrt{3} n_{y}}{2},\frac{-\sqrt{3} n_{x}-n_{y}}{2},-n_{z})}{A}{B}{(\frac{-\sqrt{3} P_{2}+P_{3}}{2},\frac{-P_{2}-\sqrt{3} P_{3}}{2},-P_{1})}{(\frac{-\sqrt{3} M_{2}+M_{3}}{2},\frac{-M_{2}-\sqrt{3} M_{3}}{2},-M_{1})}
  \MOOJointRow{\{E\mathbin{\Vert} C_{2y}\}}{(-n_{x},n_{y},-n_{z})}{A}{B}{(-P_{3},P_{2},-P_{1})}{(-M_{3},M_{2},-M_{1})}
  \MOOJointRow{\{E\mathbin{\Vert} C_{22}^{''}\}}{(\frac{n_{x}+\sqrt{3} n_{y}}{2},\frac{\sqrt{3} n_{x}-n_{y}}{2},-n_{z})}{A}{B}{(\frac{\sqrt{3} P_{2}+P_{3}}{2},\frac{-P_{2}+\sqrt{3} P_{3}}{2},-P_{1})}{(\frac{\sqrt{3} M_{2}+M_{3}}{2},\frac{-M_{2}+\sqrt{3} M_{3}}{2},-M_{1})}
  \MOOJointRow{\{E\mathbin{\Vert} C_{23}^{'}\}}{(\frac{-n_{x}+\sqrt{3} n_{y}}{2},\frac{\sqrt{3} n_{x}+n_{y}}{2},-n_{z})}{A}{B}{(\frac{\sqrt{3} P_{2}-P_{3}}{2},\frac{P_{2}+\sqrt{3} P_{3}}{2},-P_{1})}{(\frac{\sqrt{3} M_{2}-M_{3}}{2},\frac{M_{2}+\sqrt{3} M_{3}}{2},-M_{1})}
  \MOOJointRow{\{E\mathbin{\Vert} C_{2x}\}}{(n_{x},-n_{y},-n_{z})}{A}{B}{(P_{3},-P_{2},-P_{1})}{(M_{3},-M_{2},-M_{1})}
  \MOOJointRow{\{E\mathbin{\Vert} C_{22}^{'}\}}{(\frac{-n_{x}-\sqrt{3} n_{y}}{2},\frac{-\sqrt{3} n_{x}+n_{y}}{2},-n_{z})}{A}{B}{(\frac{-\sqrt{3} P_{2}-P_{3}}{2},\frac{P_{2}-\sqrt{3} P_{3}}{2},-P_{1})}{(\frac{-\sqrt{3} M_{2}-M_{3}}{2},\frac{M_{2}-\sqrt{3} M_{3}}{2},-M_{1})}
  \MOOJointRow{\{C_{2\perp}\Theta\mathbin{\Vert} E\}}{(-n_{x},-n_{y},-n_{z})}{A}{-B}{(P_{3},P_{2},P_{1})}{(-M_{3},-M_{2},-M_{1})}
  \MOOJointRow{\{C_{2\perp}\Theta\mathbin{\Vert} C_{3}^{+}\}}{(\frac{n_{x}+\sqrt{3} n_{y}}{2},\frac{-\sqrt{3} n_{x}+n_{y}}{2},-n_{z})}{A}{-B}{(\frac{-\sqrt{3} P_{2}-P_{3}}{2},\frac{-P_{2}+\sqrt{3} P_{3}}{2},P_{1})}{(\frac{\sqrt{3} M_{2}+M_{3}}{2},\frac{M_{2}-\sqrt{3} M_{3}}{2},-M_{1})}
  \MOOJointRow{\{C_{2\perp}\Theta\mathbin{\Vert} C_{3}^{-}\}}{(\frac{n_{x}-\sqrt{3} n_{y}}{2},\frac{\sqrt{3} n_{x}+n_{y}}{2},-n_{z})}{A}{-B}{(\frac{\sqrt{3} P_{2}-P_{3}}{2},\frac{-P_{2}-\sqrt{3} P_{3}}{2},P_{1})}{(\frac{-\sqrt{3} M_{2}+M_{3}}{2},\frac{M_{2}+\sqrt{3} M_{3}}{2},-M_{1})}
  \MOOJointRow{\{C_{2\perp}\Theta\mathbin{\Vert} C_{2z}\}}{(n_{x},n_{y},-n_{z})}{A}{-B}{(-P_{3},-P_{2},P_{1})}{(M_{3},M_{2},-M_{1})}
  \MOOJointRow{\{C_{2\perp}\Theta\mathbin{\Vert} C_{6}^{-}\}}{(\frac{-n_{x}-\sqrt{3} n_{y}}{2},\frac{\sqrt{3} n_{x}-n_{y}}{2},-n_{z})}{A}{-B}{(\frac{\sqrt{3} P_{2}+P_{3}}{2},\frac{P_{2}-\sqrt{3} P_{3}}{2},P_{1})}{(\frac{-\sqrt{3} M_{2}-M_{3}}{2},\frac{-M_{2}+\sqrt{3} M_{3}}{2},-M_{1})}
  \MOOJointRow{\{C_{2\perp}\Theta\mathbin{\Vert} C_{6}^{+}\}}{(\frac{-n_{x}+\sqrt{3} n_{y}}{2},\frac{-\sqrt{3} n_{x}-n_{y}}{2},-n_{z})}{A}{-B}{(\frac{-\sqrt{3} P_{2}+P_{3}}{2},\frac{P_{2}+\sqrt{3} P_{3}}{2},P_{1})}{(\frac{\sqrt{3} M_{2}-M_{3}}{2},\frac{-M_{2}-\sqrt{3} M_{3}}{2},-M_{1})}
  \MOOJointRow{\{C_{2\perp}\Theta\mathbin{\Vert} C_{23}^{''}\}}{(\frac{-n_{x}+\sqrt{3} n_{y}}{2},\frac{\sqrt{3} n_{x}+n_{y}}{2},n_{z})}{A}{-B}{(\frac{-\sqrt{3} P_{2}+P_{3}}{2},\frac{-P_{2}-\sqrt{3} P_{3}}{2},-P_{1})}{(\frac{\sqrt{3} M_{2}-M_{3}}{2},\frac{M_{2}+\sqrt{3} M_{3}}{2},M_{1})}
  \MOOJointRow{\{C_{2\perp}\Theta\mathbin{\Vert} C_{2y}\}}{(n_{x},-n_{y},n_{z})}{A}{-B}{(-P_{3},P_{2},-P_{1})}{(M_{3},-M_{2},M_{1})}
  \MOOJointRow{\{C_{2\perp}\Theta\mathbin{\Vert} C_{22}^{''}\}}{(\frac{-n_{x}-\sqrt{3} n_{y}}{2},\frac{-\sqrt{3} n_{x}+n_{y}}{2},n_{z})}{A}{-B}{(\frac{\sqrt{3} P_{2}+P_{3}}{2},\frac{-P_{2}+\sqrt{3} P_{3}}{2},-P_{1})}{(\frac{-\sqrt{3} M_{2}-M_{3}}{2},\frac{M_{2}-\sqrt{3} M_{3}}{2},M_{1})}
  \MOOJointRow{\{C_{2\perp}\Theta\mathbin{\Vert} C_{23}^{'}\}}{(\frac{n_{x}-\sqrt{3} n_{y}}{2},\frac{-\sqrt{3} n_{x}-n_{y}}{2},n_{z})}{A}{-B}{(\frac{\sqrt{3} P_{2}-P_{3}}{2},\frac{P_{2}+\sqrt{3} P_{3}}{2},-P_{1})}{(\frac{-\sqrt{3} M_{2}+M_{3}}{2},\frac{-M_{2}-\sqrt{3} M_{3}}{2},M_{1})}
  \MOOJointRow{\{C_{2\perp}\Theta\mathbin{\Vert} C_{2x}\}}{(-n_{x},n_{y},n_{z})}{A}{-B}{(P_{3},-P_{2},-P_{1})}{(-M_{3},M_{2},M_{1})}
  \MOOJointRow{\{C_{2\perp}\Theta\mathbin{\Vert} C_{22}^{'}\}}{(\frac{n_{x}+\sqrt{3} n_{y}}{2},\frac{\sqrt{3} n_{x}-n_{y}}{2},n_{z})}{A}{-B}{(\frac{-\sqrt{3} P_{2}-P_{3}}{2},\frac{P_{2}-\sqrt{3} P_{3}}{2},-P_{1})}{(\frac{\sqrt{3} M_{2}+M_{3}}{2},\frac{-M_{2}+\sqrt{3} M_{3}}{2},M_{1})}
}
\MOOJointEndTable

\MOOJointTable{Wyckoff MOOs and tensorial forms for \mbox{\texttt{177.1.2.1.L}}, \mbox{\texttt{178.1.2.1.L}}, \mbox{\texttt{179.1.2.1.L}}, \mbox{\texttt{180.1.2.1.L}}, \mbox{\texttt{181.1.2.1.L}}, \mbox{\texttt{182.1.2.1.L}}}{tab:magnetic-orientation-131,tab:moo-responses-131}
\MOOJointClass{2}{a}{\(G_{a}=\bigl\{\)\(\{E\mathbin{\Vert} E\}\),\allowbreak{} \(\{E\mathbin{\Vert} C_{3}^{+}\}\),\allowbreak{} \(\{E\mathbin{\Vert} C_{3}^{-}\}\),\allowbreak{} \(\{E\mathbin{\Vert} C_{2z}\}\),\allowbreak{} \(\{E\mathbin{\Vert} C_{6}^{-}\}\),\allowbreak{} \(\{E\mathbin{\Vert} C_{6}^{+}\}\),\allowbreak{} \(\{C_{2\perp}\mathbin{\Vert} C_{23}^{''}\}\),\allowbreak{} \(\{C_{2\perp}\mathbin{\Vert} C_{2y}\}\),\allowbreak{} \(\{C_{2\perp}\mathbin{\Vert} C_{22}^{''}\}\),\allowbreak{} \(\{C_{2\perp}\mathbin{\Vert} C_{23}^{'}\}\),\allowbreak{} \(\{C_{2\perp}\mathbin{\Vert} C_{2x}\}\),\allowbreak{} \(\{C_{2\perp}\mathbin{\Vert} C_{22}^{'}\}\)\(\bigr\}\)}{
  \MOOJointRow{\{E\mathbin{\Vert} E\}}{(0,0,1)}{A}{B}{(0,0,0)}{(0,0,0)}
  \MOOJointRow{\{\Theta\mathbin{\Vert} C_{23}^{''}\}}{(0,0,-1)}{A}{-B}{(0,0,0)}{(0,0,0)}
}
\MOOJointClass{6}{b}{\(G_{b}=\bigl\{\)\(\{E\mathbin{\Vert} E\}\),\allowbreak{} \(\{\Theta\mathbin{\Vert} C_{23}^{''}\}\),\allowbreak{} \(\{C_{2\perp}\Theta\mathbin{\Vert} C_{2z}\}\),\allowbreak{} \(\{C_{2\perp}\mathbin{\Vert} C_{23}^{'}\}\)\(\bigr\}\)}{
  \MOOJointRow{\{E\mathbin{\Vert} E\}}{(\sqrt{3},-1,0)}{A}{0}{(0,0,0)}{(\frac{M_{1}}{\sqrt{3}},M_{1},0)}
  \MOOJointRow{\{E\mathbin{\Vert} C_{3}^{+}\}}{(0,2,0)}{A}{0}{(0,0,0)}{(\frac{-2 M_{1}}{\sqrt{3}},0,0)}
  \MOOJointRow{\{E\mathbin{\Vert} C_{3}^{-}\}}{(-\sqrt{3},-1,0)}{A}{0}{(0,0,0)}{(\frac{M_{1}}{\sqrt{3}},-M_{1},0)}
  \MOOJointRow{\{E\mathbin{\Vert} C_{2z}\}}{(-\sqrt{3},1,0)}{A}{0}{(0,0,0)}{(-\frac{M_{1}}{\sqrt{3}},-M_{1},0)}
  \MOOJointRow{\{E\mathbin{\Vert} C_{6}^{-}\}}{(0,-2,0)}{A}{0}{(0,0,0)}{(\frac{2 M_{1}}{\sqrt{3}},0,0)}
  \MOOJointRow{\{E\mathbin{\Vert} C_{6}^{+}\}}{(\sqrt{3},1,0)}{A}{0}{(0,0,0)}{(-\frac{M_{1}}{\sqrt{3}},M_{1},0)}
}
\MOOJointClass{6}{c}{\(G_{c}=\bigl\{\)\(\{E\mathbin{\Vert} E\}\),\allowbreak{} \(\{\Theta\mathbin{\Vert} C_{23}^{'}\}\),\allowbreak{} \(\{C_{2\perp}\Theta\mathbin{\Vert} C_{2z}\}\),\allowbreak{} \(\{C_{2\perp}\mathbin{\Vert} C_{23}^{''}\}\)\(\bigr\}\)}{
  \MOOJointRow{\{E\mathbin{\Vert} E\}}{(1,\sqrt{3},0)}{A}{0}{(0,0,0)}{(-\sqrt{3} M_{1},M_{1},0)}
  \MOOJointRow{\{E\mathbin{\Vert} C_{3}^{+}\}}{(-2,0,0)}{A}{0}{(0,0,0)}{(0,-2 M_{1},0)}
  \MOOJointRow{\{E\mathbin{\Vert} C_{3}^{-}\}}{(1,-\sqrt{3},0)}{A}{0}{(0,0,0)}{(\sqrt{3} M_{1},M_{1},0)}
  \MOOJointRow{\{E\mathbin{\Vert} C_{2z}\}}{(-1,-\sqrt{3},0)}{A}{0}{(0,0,0)}{(\sqrt{3} M_{1},-M_{1},0)}
  \MOOJointRow{\{E\mathbin{\Vert} C_{6}^{-}\}}{(2,0,0)}{A}{0}{(0,0,0)}{(0,2 M_{1},0)}
  \MOOJointRow{\{E\mathbin{\Vert} C_{6}^{+}\}}{(-1,\sqrt{3},0)}{A}{0}{(0,0,0)}{(-\sqrt{3} M_{1},-M_{1},0)}
}
\MOOJointClass{12}{d}{\(G_{d}=\bigl\{\)\(\{E\mathbin{\Vert} E\}\),\allowbreak{} \(\{C_{2\perp}\Theta\mathbin{\Vert} C_{2z}\}\)\(\bigr\}\)}{
  \MOOJointRow{\{E\mathbin{\Vert} E\}}{(n_{x},n_{y},0)}{A}{0}{(0,0,P_{1})}{(M_{2},M_{1},0)}
  \MOOJointRow{\{E\mathbin{\Vert} C_{3}^{+}\}}{(\frac{-n_{x}-\sqrt{3} n_{y}}{2},\frac{\sqrt{3} n_{x}-n_{y}}{2},0)}{A}{0}{(0,0,P_{1})}{(\frac{-\sqrt{3} M_{1}-M_{2}}{2},\frac{-M_{1}+\sqrt{3} M_{2}}{2},0)}
  \MOOJointRow{\{E\mathbin{\Vert} C_{3}^{-}\}}{(\frac{-n_{x}+\sqrt{3} n_{y}}{2},\frac{-\sqrt{3} n_{x}-n_{y}}{2},0)}{A}{0}{(0,0,P_{1})}{(\frac{\sqrt{3} M_{1}-M_{2}}{2},\frac{-M_{1}-\sqrt{3} M_{2}}{2},0)}
  \MOOJointRow{\{E\mathbin{\Vert} C_{2z}\}}{(-n_{x},-n_{y},0)}{A}{0}{(0,0,P_{1})}{(-M_{2},-M_{1},0)}
  \MOOJointRow{\{E\mathbin{\Vert} C_{6}^{-}\}}{(\frac{n_{x}+\sqrt{3} n_{y}}{2},\frac{-\sqrt{3} n_{x}+n_{y}}{2},0)}{A}{0}{(0,0,P_{1})}{(\frac{\sqrt{3} M_{1}+M_{2}}{2},\frac{M_{1}-\sqrt{3} M_{2}}{2},0)}
  \MOOJointRow{\{E\mathbin{\Vert} C_{6}^{+}\}}{(\frac{n_{x}-\sqrt{3} n_{y}}{2},\frac{\sqrt{3} n_{x}+n_{y}}{2},0)}{A}{0}{(0,0,P_{1})}{(\frac{-\sqrt{3} M_{1}+M_{2}}{2},\frac{M_{1}+\sqrt{3} M_{2}}{2},0)}
  \MOOJointRow{\{\Theta\mathbin{\Vert} C_{23}^{''}\}}{(\frac{n_{x}-\sqrt{3} n_{y}}{2},\frac{-\sqrt{3} n_{x}-n_{y}}{2},0)}{A}{0}{(0,0,-P_{1})}{(\frac{\sqrt{3} M_{1}-M_{2}}{2},\frac{M_{1}+\sqrt{3} M_{2}}{2},0)}
  \MOOJointRow{\{\Theta\mathbin{\Vert} C_{2y}\}}{(-n_{x},n_{y},0)}{A}{0}{(0,0,-P_{1})}{(M_{2},-M_{1},0)}
  \MOOJointRow{\{\Theta\mathbin{\Vert} C_{22}^{''}\}}{(\frac{n_{x}+\sqrt{3} n_{y}}{2},\frac{\sqrt{3} n_{x}-n_{y}}{2},0)}{A}{0}{(0,0,-P_{1})}{(\frac{-\sqrt{3} M_{1}-M_{2}}{2},\frac{M_{1}-\sqrt{3} M_{2}}{2},0)}
  \MOOJointRow{\{\Theta\mathbin{\Vert} C_{23}^{'}\}}{(\frac{-n_{x}+\sqrt{3} n_{y}}{2},\frac{\sqrt{3} n_{x}+n_{y}}{2},0)}{A}{0}{(0,0,-P_{1})}{(\frac{-\sqrt{3} M_{1}+M_{2}}{2},\frac{-M_{1}-\sqrt{3} M_{2}}{2},0)}
  \MOOJointRow{\{\Theta\mathbin{\Vert} C_{2x}\}}{(n_{x},-n_{y},0)}{A}{0}{(0,0,-P_{1})}{(-M_{2},M_{1},0)}
  \MOOJointRow{\{\Theta\mathbin{\Vert} C_{22}^{'}\}}{(\frac{-n_{x}-\sqrt{3} n_{y}}{2},\frac{-\sqrt{3} n_{x}+n_{y}}{2},0)}{A}{0}{(0,0,-P_{1})}{(\frac{\sqrt{3} M_{1}+M_{2}}{2},\frac{-M_{1}+\sqrt{3} M_{2}}{2},0)}
}
\MOOJointClass{12}{e}{\(G_{e}=\bigl\{\)\(\{E\mathbin{\Vert} E\}\),\allowbreak{} \(\{C_{2\perp}\mathbin{\Vert} C_{23}^{''}\}\)\(\bigr\}\)}{
  \MOOJointRow{\{E\mathbin{\Vert} E\}}{(n_{x},\sqrt{3} n_{x},n_{z})}{A}{B}{(-\sqrt{3} P_{1},P_{1},0)}{(-\sqrt{3} M_{1},M_{1},0)}
  \MOOJointRow{\{E\mathbin{\Vert} C_{3}^{+}\}}{(-2 n_{x},0,n_{z})}{A}{B}{(0,-2 P_{1},0)}{(0,-2 M_{1},0)}
  \MOOJointRow{\{E\mathbin{\Vert} C_{3}^{-}\}}{(n_{x},-\sqrt{3} n_{x},n_{z})}{A}{B}{(\sqrt{3} P_{1},P_{1},0)}{(\sqrt{3} M_{1},M_{1},0)}
  \MOOJointRow{\{E\mathbin{\Vert} C_{2z}\}}{(-n_{x},-\sqrt{3} n_{x},n_{z})}{A}{B}{(\sqrt{3} P_{1},-P_{1},0)}{(\sqrt{3} M_{1},-M_{1},0)}
  \MOOJointRow{\{E\mathbin{\Vert} C_{6}^{-}\}}{(2 n_{x},0,n_{z})}{A}{B}{(0,2 P_{1},0)}{(0,2 M_{1},0)}
  \MOOJointRow{\{E\mathbin{\Vert} C_{6}^{+}\}}{(-n_{x},\sqrt{3} n_{x},n_{z})}{A}{B}{(-\sqrt{3} P_{1},-P_{1},0)}{(-\sqrt{3} M_{1},-M_{1},0)}
  \MOOJointRow{\{\Theta\mathbin{\Vert} C_{23}^{''}\}}{(-n_{x},-\sqrt{3} n_{x},-n_{z})}{A}{-B}{(-\sqrt{3} P_{1},P_{1},0)}{(\sqrt{3} M_{1},-M_{1},0)}
  \MOOJointRow{\{\Theta\mathbin{\Vert} C_{2y}\}}{(-n_{x},\sqrt{3} n_{x},-n_{z})}{A}{-B}{(\sqrt{3} P_{1},P_{1},0)}{(-\sqrt{3} M_{1},-M_{1},0)}
  \MOOJointRow{\{\Theta\mathbin{\Vert} C_{22}^{''}\}}{(2 n_{x},0,-n_{z})}{A}{-B}{(0,-2 P_{1},0)}{(0,2 M_{1},0)}
  \MOOJointRow{\{\Theta\mathbin{\Vert} C_{23}^{'}\}}{(n_{x},\sqrt{3} n_{x},-n_{z})}{A}{-B}{(\sqrt{3} P_{1},-P_{1},0)}{(-\sqrt{3} M_{1},M_{1},0)}
  \MOOJointRow{\{\Theta\mathbin{\Vert} C_{2x}\}}{(n_{x},-\sqrt{3} n_{x},-n_{z})}{A}{-B}{(-\sqrt{3} P_{1},-P_{1},0)}{(\sqrt{3} M_{1},M_{1},0)}
  \MOOJointRow{\{\Theta\mathbin{\Vert} C_{22}^{'}\}}{(-2 n_{x},0,-n_{z})}{A}{-B}{(0,2 P_{1},0)}{(0,-2 M_{1},0)}
}
\MOOJointClass{12}{f}{\(G_{f}=\bigl\{\)\(\{E\mathbin{\Vert} E\}\),\allowbreak{} \(\{C_{2\perp}\mathbin{\Vert} C_{23}^{'}\}\)\(\bigr\}\)}{
  \MOOJointRow{\{E\mathbin{\Vert} E\}}{(\sqrt{3} n_{x},-n_{x},n_{z})}{A}{B}{(\frac{P_{1}}{\sqrt{3}},P_{1},0)}{(\frac{M_{1}}{\sqrt{3}},M_{1},0)}
  \MOOJointRow{\{E\mathbin{\Vert} C_{3}^{+}\}}{(0,2 n_{x},n_{z})}{A}{B}{(\frac{-2 P_{1}}{\sqrt{3}},0,0)}{(\frac{-2 M_{1}}{\sqrt{3}},0,0)}
  \MOOJointRow{\{E\mathbin{\Vert} C_{3}^{-}\}}{(-\sqrt{3} n_{x},-n_{x},n_{z})}{A}{B}{(\frac{P_{1}}{\sqrt{3}},-P_{1},0)}{(\frac{M_{1}}{\sqrt{3}},-M_{1},0)}
  \MOOJointRow{\{E\mathbin{\Vert} C_{2z}\}}{(-\sqrt{3} n_{x},n_{x},n_{z})}{A}{B}{(-\frac{P_{1}}{\sqrt{3}},-P_{1},0)}{(-\frac{M_{1}}{\sqrt{3}},-M_{1},0)}
  \MOOJointRow{\{E\mathbin{\Vert} C_{6}^{-}\}}{(0,-2 n_{x},n_{z})}{A}{B}{(\frac{2 P_{1}}{\sqrt{3}},0,0)}{(\frac{2 M_{1}}{\sqrt{3}},0,0)}
  \MOOJointRow{\{E\mathbin{\Vert} C_{6}^{+}\}}{(\sqrt{3} n_{x},n_{x},n_{z})}{A}{B}{(-\frac{P_{1}}{\sqrt{3}},P_{1},0)}{(-\frac{M_{1}}{\sqrt{3}},M_{1},0)}
  \MOOJointRow{\{\Theta\mathbin{\Vert} C_{23}^{''}\}}{(\sqrt{3} n_{x},-n_{x},-n_{z})}{A}{-B}{(-\frac{P_{1}}{\sqrt{3}},-P_{1},0)}{(\frac{M_{1}}{\sqrt{3}},M_{1},0)}
  \MOOJointRow{\{\Theta\mathbin{\Vert} C_{2y}\}}{(-\sqrt{3} n_{x},-n_{x},-n_{z})}{A}{-B}{(-\frac{P_{1}}{\sqrt{3}},P_{1},0)}{(\frac{M_{1}}{\sqrt{3}},-M_{1},0)}
  \MOOJointRow{\{\Theta\mathbin{\Vert} C_{22}^{''}\}}{(0,2 n_{x},-n_{z})}{A}{-B}{(\frac{2 P_{1}}{\sqrt{3}},0,0)}{(\frac{-2 M_{1}}{\sqrt{3}},0,0)}
  \MOOJointRow{\{\Theta\mathbin{\Vert} C_{23}^{'}\}}{(-\sqrt{3} n_{x},n_{x},-n_{z})}{A}{-B}{(\frac{P_{1}}{\sqrt{3}},P_{1},0)}{(-\frac{M_{1}}{\sqrt{3}},-M_{1},0)}
  \MOOJointRow{\{\Theta\mathbin{\Vert} C_{2x}\}}{(\sqrt{3} n_{x},n_{x},-n_{z})}{A}{-B}{(\frac{P_{1}}{\sqrt{3}},-P_{1},0)}{(-\frac{M_{1}}{\sqrt{3}},M_{1},0)}
  \MOOJointRow{\{\Theta\mathbin{\Vert} C_{22}^{'}\}}{(0,-2 n_{x},-n_{z})}{A}{-B}{(\frac{-2 P_{1}}{\sqrt{3}},0,0)}{(\frac{2 M_{1}}{\sqrt{3}},0,0)}
}
\MOOJointClass{24}{g}{\(G_{g}=\bigl\{\)\(\{E\mathbin{\Vert} E\}\)\(\bigr\}\)}{
  \MOOJointRow{\{E\mathbin{\Vert} E\}}{(n_{x},n_{y},n_{z})}{A}{B}{(P_{3},P_{2},P_{1})}{(M_{3},M_{2},M_{1})}
  \MOOJointRow{\{E\mathbin{\Vert} C_{3}^{+}\}}{(\frac{-n_{x}-\sqrt{3} n_{y}}{2},\frac{\sqrt{3} n_{x}-n_{y}}{2},n_{z})}{A}{B}{(\frac{-\sqrt{3} P_{2}-P_{3}}{2},\frac{-P_{2}+\sqrt{3} P_{3}}{2},P_{1})}{(\frac{-\sqrt{3} M_{2}-M_{3}}{2},\frac{-M_{2}+\sqrt{3} M_{3}}{2},M_{1})}
  \MOOJointRow{\{E\mathbin{\Vert} C_{3}^{-}\}}{(\frac{-n_{x}+\sqrt{3} n_{y}}{2},\frac{-\sqrt{3} n_{x}-n_{y}}{2},n_{z})}{A}{B}{(\frac{\sqrt{3} P_{2}-P_{3}}{2},\frac{-P_{2}-\sqrt{3} P_{3}}{2},P_{1})}{(\frac{\sqrt{3} M_{2}-M_{3}}{2},\frac{-M_{2}-\sqrt{3} M_{3}}{2},M_{1})}
  \MOOJointRow{\{E\mathbin{\Vert} C_{2z}\}}{(-n_{x},-n_{y},n_{z})}{A}{B}{(-P_{3},-P_{2},P_{1})}{(-M_{3},-M_{2},M_{1})}
  \MOOJointRow{\{E\mathbin{\Vert} C_{6}^{-}\}}{(\frac{n_{x}+\sqrt{3} n_{y}}{2},\frac{-\sqrt{3} n_{x}+n_{y}}{2},n_{z})}{A}{B}{(\frac{\sqrt{3} P_{2}+P_{3}}{2},\frac{P_{2}-\sqrt{3} P_{3}}{2},P_{1})}{(\frac{\sqrt{3} M_{2}+M_{3}}{2},\frac{M_{2}-\sqrt{3} M_{3}}{2},M_{1})}
  \MOOJointRow{\{E\mathbin{\Vert} C_{6}^{+}\}}{(\frac{n_{x}-\sqrt{3} n_{y}}{2},\frac{\sqrt{3} n_{x}+n_{y}}{2},n_{z})}{A}{B}{(\frac{-\sqrt{3} P_{2}+P_{3}}{2},\frac{P_{2}+\sqrt{3} P_{3}}{2},P_{1})}{(\frac{-\sqrt{3} M_{2}+M_{3}}{2},\frac{M_{2}+\sqrt{3} M_{3}}{2},M_{1})}
  \MOOJointRow{\{\Theta\mathbin{\Vert} C_{23}^{''}\}}{(\frac{n_{x}-\sqrt{3} n_{y}}{2},\frac{-\sqrt{3} n_{x}-n_{y}}{2},-n_{z})}{A}{-B}{(\frac{-\sqrt{3} P_{2}+P_{3}}{2},\frac{-P_{2}-\sqrt{3} P_{3}}{2},-P_{1})}{(\frac{\sqrt{3} M_{2}-M_{3}}{2},\frac{M_{2}+\sqrt{3} M_{3}}{2},M_{1})}
  \MOOJointRow{\{\Theta\mathbin{\Vert} C_{2y}\}}{(-n_{x},n_{y},-n_{z})}{A}{-B}{(-P_{3},P_{2},-P_{1})}{(M_{3},-M_{2},M_{1})}
  \MOOJointRow{\{\Theta\mathbin{\Vert} C_{22}^{''}\}}{(\frac{n_{x}+\sqrt{3} n_{y}}{2},\frac{\sqrt{3} n_{x}-n_{y}}{2},-n_{z})}{A}{-B}{(\frac{\sqrt{3} P_{2}+P_{3}}{2},\frac{-P_{2}+\sqrt{3} P_{3}}{2},-P_{1})}{(\frac{-\sqrt{3} M_{2}-M_{3}}{2},\frac{M_{2}-\sqrt{3} M_{3}}{2},M_{1})}
  \MOOJointRow{\{\Theta\mathbin{\Vert} C_{23}^{'}\}}{(\frac{-n_{x}+\sqrt{3} n_{y}}{2},\frac{\sqrt{3} n_{x}+n_{y}}{2},-n_{z})}{A}{-B}{(\frac{\sqrt{3} P_{2}-P_{3}}{2},\frac{P_{2}+\sqrt{3} P_{3}}{2},-P_{1})}{(\frac{-\sqrt{3} M_{2}+M_{3}}{2},\frac{-M_{2}-\sqrt{3} M_{3}}{2},M_{1})}
  \MOOJointRow{\{\Theta\mathbin{\Vert} C_{2x}\}}{(n_{x},-n_{y},-n_{z})}{A}{-B}{(P_{3},-P_{2},-P_{1})}{(-M_{3},M_{2},M_{1})}
  \MOOJointRow{\{\Theta\mathbin{\Vert} C_{22}^{'}\}}{(\frac{-n_{x}-\sqrt{3} n_{y}}{2},\frac{-\sqrt{3} n_{x}+n_{y}}{2},-n_{z})}{A}{-B}{(\frac{-\sqrt{3} P_{2}-P_{3}}{2},\frac{P_{2}-\sqrt{3} P_{3}}{2},-P_{1})}{(\frac{\sqrt{3} M_{2}+M_{3}}{2},\frac{-M_{2}+\sqrt{3} M_{3}}{2},M_{1})}
  \MOOJointRow{\{C_{2\perp}\Theta\mathbin{\Vert} E\}}{(-n_{x},-n_{y},-n_{z})}{A}{-B}{(P_{3},P_{2},P_{1})}{(-M_{3},-M_{2},-M_{1})}
  \MOOJointRow{\{C_{2\perp}\Theta\mathbin{\Vert} C_{3}^{+}\}}{(\frac{n_{x}+\sqrt{3} n_{y}}{2},\frac{-\sqrt{3} n_{x}+n_{y}}{2},-n_{z})}{A}{-B}{(\frac{-\sqrt{3} P_{2}-P_{3}}{2},\frac{-P_{2}+\sqrt{3} P_{3}}{2},P_{1})}{(\frac{\sqrt{3} M_{2}+M_{3}}{2},\frac{M_{2}-\sqrt{3} M_{3}}{2},-M_{1})}
  \MOOJointRow{\{C_{2\perp}\Theta\mathbin{\Vert} C_{3}^{-}\}}{(\frac{n_{x}-\sqrt{3} n_{y}}{2},\frac{\sqrt{3} n_{x}+n_{y}}{2},-n_{z})}{A}{-B}{(\frac{\sqrt{3} P_{2}-P_{3}}{2},\frac{-P_{2}-\sqrt{3} P_{3}}{2},P_{1})}{(\frac{-\sqrt{3} M_{2}+M_{3}}{2},\frac{M_{2}+\sqrt{3} M_{3}}{2},-M_{1})}
  \MOOJointRow{\{C_{2\perp}\Theta\mathbin{\Vert} C_{2z}\}}{(n_{x},n_{y},-n_{z})}{A}{-B}{(-P_{3},-P_{2},P_{1})}{(M_{3},M_{2},-M_{1})}
  \MOOJointRow{\{C_{2\perp}\Theta\mathbin{\Vert} C_{6}^{-}\}}{(\frac{-n_{x}-\sqrt{3} n_{y}}{2},\frac{\sqrt{3} n_{x}-n_{y}}{2},-n_{z})}{A}{-B}{(\frac{\sqrt{3} P_{2}+P_{3}}{2},\frac{P_{2}-\sqrt{3} P_{3}}{2},P_{1})}{(\frac{-\sqrt{3} M_{2}-M_{3}}{2},\frac{-M_{2}+\sqrt{3} M_{3}}{2},-M_{1})}
  \MOOJointRow{\{C_{2\perp}\Theta\mathbin{\Vert} C_{6}^{+}\}}{(\frac{-n_{x}+\sqrt{3} n_{y}}{2},\frac{-\sqrt{3} n_{x}-n_{y}}{2},-n_{z})}{A}{-B}{(\frac{-\sqrt{3} P_{2}+P_{3}}{2},\frac{P_{2}+\sqrt{3} P_{3}}{2},P_{1})}{(\frac{\sqrt{3} M_{2}-M_{3}}{2},\frac{-M_{2}-\sqrt{3} M_{3}}{2},-M_{1})}
  \MOOJointRow{\{C_{2\perp}\mathbin{\Vert} C_{23}^{''}\}}{(\frac{-n_{x}+\sqrt{3} n_{y}}{2},\frac{\sqrt{3} n_{x}+n_{y}}{2},n_{z})}{A}{B}{(\frac{-\sqrt{3} P_{2}+P_{3}}{2},\frac{-P_{2}-\sqrt{3} P_{3}}{2},-P_{1})}{(\frac{-\sqrt{3} M_{2}+M_{3}}{2},\frac{-M_{2}-\sqrt{3} M_{3}}{2},-M_{1})}
  \MOOJointRow{\{C_{2\perp}\mathbin{\Vert} C_{2y}\}}{(n_{x},-n_{y},n_{z})}{A}{B}{(-P_{3},P_{2},-P_{1})}{(-M_{3},M_{2},-M_{1})}
  \MOOJointRow{\{C_{2\perp}\mathbin{\Vert} C_{22}^{''}\}}{(\frac{-n_{x}-\sqrt{3} n_{y}}{2},\frac{-\sqrt{3} n_{x}+n_{y}}{2},n_{z})}{A}{B}{(\frac{\sqrt{3} P_{2}+P_{3}}{2},\frac{-P_{2}+\sqrt{3} P_{3}}{2},-P_{1})}{(\frac{\sqrt{3} M_{2}+M_{3}}{2},\frac{-M_{2}+\sqrt{3} M_{3}}{2},-M_{1})}
  \MOOJointRow{\{C_{2\perp}\mathbin{\Vert} C_{23}^{'}\}}{(\frac{n_{x}-\sqrt{3} n_{y}}{2},\frac{-\sqrt{3} n_{x}-n_{y}}{2},n_{z})}{A}{B}{(\frac{\sqrt{3} P_{2}-P_{3}}{2},\frac{P_{2}+\sqrt{3} P_{3}}{2},-P_{1})}{(\frac{\sqrt{3} M_{2}-M_{3}}{2},\frac{M_{2}+\sqrt{3} M_{3}}{2},-M_{1})}
  \MOOJointRow{\{C_{2\perp}\mathbin{\Vert} C_{2x}\}}{(-n_{x},n_{y},n_{z})}{A}{B}{(P_{3},-P_{2},-P_{1})}{(M_{3},-M_{2},-M_{1})}
  \MOOJointRow{\{C_{2\perp}\mathbin{\Vert} C_{22}^{'}\}}{(\frac{n_{x}+\sqrt{3} n_{y}}{2},\frac{\sqrt{3} n_{x}-n_{y}}{2},n_{z})}{A}{B}{(\frac{-\sqrt{3} P_{2}-P_{3}}{2},\frac{P_{2}-\sqrt{3} P_{3}}{2},-P_{1})}{(\frac{-\sqrt{3} M_{2}-M_{3}}{2},\frac{M_{2}-\sqrt{3} M_{3}}{2},-M_{1})}
}
\MOOJointEndTable

\MOOJointTable{Wyckoff MOOs and tensorial forms for \mbox{\texttt{177.1.2.2.L}}, \mbox{\texttt{178.1.2.2.L}}, \mbox{\texttt{179.1.2.2.L}}, \mbox{\texttt{180.1.2.2.L}}, \mbox{\texttt{181.1.2.2.L}}, \mbox{\texttt{182.1.2.2.L}}}{tab:magnetic-orientation-132,tab:moo-responses-132}
\MOOJointClass{2}{a}{\(G_{a}=\bigl\{\)\(\{E\mathbin{\Vert} E\}\),\allowbreak{} \(\{E\mathbin{\Vert} C_{3}^{+}\}\),\allowbreak{} \(\{E\mathbin{\Vert} C_{3}^{-}\}\),\allowbreak{} \(\{\Theta\mathbin{\Vert} C_{2z}\}\),\allowbreak{} \(\{\Theta\mathbin{\Vert} C_{6}^{-}\}\),\allowbreak{} \(\{\Theta\mathbin{\Vert} C_{6}^{+}\}\),\allowbreak{} \(\{C_{2\perp}\Theta\mathbin{\Vert} C_{23}^{''}\}\),\allowbreak{} \(\{C_{2\perp}\Theta\mathbin{\Vert} C_{2y}\}\),\allowbreak{} \(\{C_{2\perp}\Theta\mathbin{\Vert} C_{22}^{''}\}\),\allowbreak{} \(\{C_{2\perp}\mathbin{\Vert} C_{23}^{'}\}\),\allowbreak{} \(\{C_{2\perp}\mathbin{\Vert} C_{2x}\}\),\allowbreak{} \(\{C_{2\perp}\mathbin{\Vert} C_{22}^{'}\}\)\(\bigr\}\)}{
  \MOOJointRow{\{E\mathbin{\Vert} E\}}{(0,0,1)}{A}{0}{(0,0,0)}{(0,0,0)}
  \MOOJointRow{\{E\mathbin{\Vert} C_{23}^{''}\}}{(0,0,-1)}{A}{0}{(0,0,0)}{(0,0,0)}
}
\MOOJointClass{6}{b}{\(G_{b}=\bigl\{\)\(\{E\mathbin{\Vert} E\}\),\allowbreak{} \(\{E\mathbin{\Vert} C_{23}^{''}\}\),\allowbreak{} \(\{C_{2\perp}\mathbin{\Vert} C_{2z}\}\),\allowbreak{} \(\{C_{2\perp}\mathbin{\Vert} C_{23}^{'}\}\)\(\bigr\}\)}{
  \MOOJointRow{\{E\mathbin{\Vert} E\}}{(\sqrt{3},-1,0)}{A}{B}{(0,0,0)}{(0,0,0)}
  \MOOJointRow{\{E\mathbin{\Vert} C_{3}^{+}\}}{(0,2,0)}{A}{B}{(0,0,0)}{(0,0,0)}
  \MOOJointRow{\{E\mathbin{\Vert} C_{3}^{-}\}}{(-\sqrt{3},-1,0)}{A}{B}{(0,0,0)}{(0,0,0)}
  \MOOJointRow{\{\Theta\mathbin{\Vert} C_{2z}\}}{(-\sqrt{3},1,0)}{A}{-B}{(0,0,0)}{(0,0,0)}
  \MOOJointRow{\{\Theta\mathbin{\Vert} C_{6}^{-}\}}{(0,-2,0)}{A}{-B}{(0,0,0)}{(0,0,0)}
  \MOOJointRow{\{\Theta\mathbin{\Vert} C_{6}^{+}\}}{(\sqrt{3},1,0)}{A}{-B}{(0,0,0)}{(0,0,0)}
}
\MOOJointClass{6}{c}{\(G_{c}=\bigl\{\)\(\{E\mathbin{\Vert} E\}\),\allowbreak{} \(\{\Theta\mathbin{\Vert} C_{23}^{'}\}\),\allowbreak{} \(\{C_{2\perp}\Theta\mathbin{\Vert} C_{23}^{''}\}\),\allowbreak{} \(\{C_{2\perp}\mathbin{\Vert} C_{2z}\}\)\(\bigr\}\)}{
  \MOOJointRow{\{E\mathbin{\Vert} E\}}{(1,\sqrt{3},0)}{A}{0}{(0,0,0)}{(0,0,M_{1})}
  \MOOJointRow{\{E\mathbin{\Vert} C_{3}^{+}\}}{(-2,0,0)}{A}{0}{(0,0,0)}{(0,0,M_{1})}
  \MOOJointRow{\{E\mathbin{\Vert} C_{3}^{-}\}}{(1,-\sqrt{3},0)}{A}{0}{(0,0,0)}{(0,0,M_{1})}
  \MOOJointRow{\{E\mathbin{\Vert} C_{23}^{''}\}}{(-1,-\sqrt{3},0)}{A}{0}{(0,0,0)}{(0,0,-M_{1})}
  \MOOJointRow{\{E\mathbin{\Vert} C_{2y}\}}{(-1,\sqrt{3},0)}{A}{0}{(0,0,0)}{(0,0,-M_{1})}
  \MOOJointRow{\{E\mathbin{\Vert} C_{22}^{''}\}}{(2,0,0)}{A}{0}{(0,0,0)}{(0,0,-M_{1})}
}
\MOOJointClass{12}{d}{\(G_{d}=\bigl\{\)\(\{E\mathbin{\Vert} E\}\),\allowbreak{} \(\{C_{2\perp}\mathbin{\Vert} C_{2z}\}\)\(\bigr\}\)}{
  \MOOJointRow{\{E\mathbin{\Vert} E\}}{(n_{x},n_{y},0)}{A}{B}{(0,0,P_{1})}{(0,0,M_{1})}
  \MOOJointRow{\{E\mathbin{\Vert} C_{3}^{+}\}}{(\frac{-n_{x}-\sqrt{3} n_{y}}{2},\frac{\sqrt{3} n_{x}-n_{y}}{2},0)}{A}{B}{(0,0,P_{1})}{(0,0,M_{1})}
  \MOOJointRow{\{E\mathbin{\Vert} C_{3}^{-}\}}{(\frac{-n_{x}+\sqrt{3} n_{y}}{2},\frac{-\sqrt{3} n_{x}-n_{y}}{2},0)}{A}{B}{(0,0,P_{1})}{(0,0,M_{1})}
  \MOOJointRow{\{E\mathbin{\Vert} C_{23}^{''}\}}{(\frac{n_{x}-\sqrt{3} n_{y}}{2},\frac{-\sqrt{3} n_{x}-n_{y}}{2},0)}{A}{B}{(0,0,-P_{1})}{(0,0,-M_{1})}
  \MOOJointRow{\{E\mathbin{\Vert} C_{2y}\}}{(-n_{x},n_{y},0)}{A}{B}{(0,0,-P_{1})}{(0,0,-M_{1})}
  \MOOJointRow{\{E\mathbin{\Vert} C_{22}^{''}\}}{(\frac{n_{x}+\sqrt{3} n_{y}}{2},\frac{\sqrt{3} n_{x}-n_{y}}{2},0)}{A}{B}{(0,0,-P_{1})}{(0,0,-M_{1})}
  \MOOJointRow{\{\Theta\mathbin{\Vert} C_{2z}\}}{(-n_{x},-n_{y},0)}{A}{-B}{(0,0,P_{1})}{(0,0,-M_{1})}
  \MOOJointRow{\{\Theta\mathbin{\Vert} C_{6}^{-}\}}{(\frac{n_{x}+\sqrt{3} n_{y}}{2},\frac{-\sqrt{3} n_{x}+n_{y}}{2},0)}{A}{-B}{(0,0,P_{1})}{(0,0,-M_{1})}
  \MOOJointRow{\{\Theta\mathbin{\Vert} C_{6}^{+}\}}{(\frac{n_{x}-\sqrt{3} n_{y}}{2},\frac{\sqrt{3} n_{x}+n_{y}}{2},0)}{A}{-B}{(0,0,P_{1})}{(0,0,-M_{1})}
  \MOOJointRow{\{\Theta\mathbin{\Vert} C_{23}^{'}\}}{(\frac{-n_{x}+\sqrt{3} n_{y}}{2},\frac{\sqrt{3} n_{x}+n_{y}}{2},0)}{A}{-B}{(0,0,-P_{1})}{(0,0,M_{1})}
  \MOOJointRow{\{\Theta\mathbin{\Vert} C_{2x}\}}{(n_{x},-n_{y},0)}{A}{-B}{(0,0,-P_{1})}{(0,0,M_{1})}
  \MOOJointRow{\{\Theta\mathbin{\Vert} C_{22}^{'}\}}{(\frac{-n_{x}-\sqrt{3} n_{y}}{2},\frac{-\sqrt{3} n_{x}+n_{y}}{2},0)}{A}{-B}{(0,0,-P_{1})}{(0,0,M_{1})}
}
\MOOJointClass{12}{e}{\(G_{e}=\bigl\{\)\(\{E\mathbin{\Vert} E\}\),\allowbreak{} \(\{C_{2\perp}\Theta\mathbin{\Vert} C_{23}^{''}\}\)\(\bigr\}\)}{
  \MOOJointRow{\{E\mathbin{\Vert} E\}}{(n_{x},\sqrt{3} n_{x},n_{z})}{A}{0}{(-\sqrt{3} P_{1},P_{1},0)}{(\frac{M_{2}}{\sqrt{3}},M_{2},M_{1})}
  \MOOJointRow{\{E\mathbin{\Vert} C_{3}^{+}\}}{(-2 n_{x},0,n_{z})}{A}{0}{(0,-2 P_{1},0)}{(\frac{-2 M_{2}}{\sqrt{3}},0,M_{1})}
  \MOOJointRow{\{E\mathbin{\Vert} C_{3}^{-}\}}{(n_{x},-\sqrt{3} n_{x},n_{z})}{A}{0}{(\sqrt{3} P_{1},P_{1},0)}{(\frac{M_{2}}{\sqrt{3}},-M_{2},M_{1})}
  \MOOJointRow{\{E\mathbin{\Vert} C_{23}^{''}\}}{(-n_{x},-\sqrt{3} n_{x},-n_{z})}{A}{0}{(-\sqrt{3} P_{1},P_{1},0)}{(-\frac{M_{2}}{\sqrt{3}},-M_{2},-M_{1})}
  \MOOJointRow{\{E\mathbin{\Vert} C_{2y}\}}{(-n_{x},\sqrt{3} n_{x},-n_{z})}{A}{0}{(\sqrt{3} P_{1},P_{1},0)}{(-\frac{M_{2}}{\sqrt{3}},M_{2},-M_{1})}
  \MOOJointRow{\{E\mathbin{\Vert} C_{22}^{''}\}}{(2 n_{x},0,-n_{z})}{A}{0}{(0,-2 P_{1},0)}{(\frac{2 M_{2}}{\sqrt{3}},0,-M_{1})}
  \MOOJointRow{\{\Theta\mathbin{\Vert} C_{2z}\}}{(-n_{x},-\sqrt{3} n_{x},n_{z})}{A}{0}{(\sqrt{3} P_{1},-P_{1},0)}{(\frac{M_{2}}{\sqrt{3}},M_{2},-M_{1})}
  \MOOJointRow{\{\Theta\mathbin{\Vert} C_{6}^{-}\}}{(2 n_{x},0,n_{z})}{A}{0}{(0,2 P_{1},0)}{(\frac{-2 M_{2}}{\sqrt{3}},0,-M_{1})}
  \MOOJointRow{\{\Theta\mathbin{\Vert} C_{6}^{+}\}}{(-n_{x},\sqrt{3} n_{x},n_{z})}{A}{0}{(-\sqrt{3} P_{1},-P_{1},0)}{(\frac{M_{2}}{\sqrt{3}},-M_{2},-M_{1})}
  \MOOJointRow{\{\Theta\mathbin{\Vert} C_{23}^{'}\}}{(n_{x},\sqrt{3} n_{x},-n_{z})}{A}{0}{(\sqrt{3} P_{1},-P_{1},0)}{(-\frac{M_{2}}{\sqrt{3}},-M_{2},M_{1})}
  \MOOJointRow{\{\Theta\mathbin{\Vert} C_{2x}\}}{(n_{x},-\sqrt{3} n_{x},-n_{z})}{A}{0}{(-\sqrt{3} P_{1},-P_{1},0)}{(-\frac{M_{2}}{\sqrt{3}},M_{2},M_{1})}
  \MOOJointRow{\{\Theta\mathbin{\Vert} C_{22}^{'}\}}{(-2 n_{x},0,-n_{z})}{A}{0}{(0,2 P_{1},0)}{(\frac{2 M_{2}}{\sqrt{3}},0,M_{1})}
}
\MOOJointClass{12}{f}{\(G_{f}=\bigl\{\)\(\{E\mathbin{\Vert} E\}\),\allowbreak{} \(\{C_{2\perp}\mathbin{\Vert} C_{23}^{'}\}\)\(\bigr\}\)}{
  \MOOJointRow{\{E\mathbin{\Vert} E\}}{(\sqrt{3} n_{x},-n_{x},n_{z})}{A}{B}{(\frac{P_{1}}{\sqrt{3}},P_{1},0)}{(\frac{M_{1}}{\sqrt{3}},M_{1},0)}
  \MOOJointRow{\{E\mathbin{\Vert} C_{3}^{+}\}}{(0,2 n_{x},n_{z})}{A}{B}{(\frac{-2 P_{1}}{\sqrt{3}},0,0)}{(\frac{-2 M_{1}}{\sqrt{3}},0,0)}
  \MOOJointRow{\{E\mathbin{\Vert} C_{3}^{-}\}}{(-\sqrt{3} n_{x},-n_{x},n_{z})}{A}{B}{(\frac{P_{1}}{\sqrt{3}},-P_{1},0)}{(\frac{M_{1}}{\sqrt{3}},-M_{1},0)}
  \MOOJointRow{\{E\mathbin{\Vert} C_{23}^{''}\}}{(\sqrt{3} n_{x},-n_{x},-n_{z})}{A}{B}{(-\frac{P_{1}}{\sqrt{3}},-P_{1},0)}{(-\frac{M_{1}}{\sqrt{3}},-M_{1},0)}
  \MOOJointRow{\{E\mathbin{\Vert} C_{2y}\}}{(-\sqrt{3} n_{x},-n_{x},-n_{z})}{A}{B}{(-\frac{P_{1}}{\sqrt{3}},P_{1},0)}{(-\frac{M_{1}}{\sqrt{3}},M_{1},0)}
  \MOOJointRow{\{E\mathbin{\Vert} C_{22}^{''}\}}{(0,2 n_{x},-n_{z})}{A}{B}{(\frac{2 P_{1}}{\sqrt{3}},0,0)}{(\frac{2 M_{1}}{\sqrt{3}},0,0)}
  \MOOJointRow{\{\Theta\mathbin{\Vert} C_{2z}\}}{(-\sqrt{3} n_{x},n_{x},n_{z})}{A}{-B}{(-\frac{P_{1}}{\sqrt{3}},-P_{1},0)}{(\frac{M_{1}}{\sqrt{3}},M_{1},0)}
  \MOOJointRow{\{\Theta\mathbin{\Vert} C_{6}^{-}\}}{(0,-2 n_{x},n_{z})}{A}{-B}{(\frac{2 P_{1}}{\sqrt{3}},0,0)}{(\frac{-2 M_{1}}{\sqrt{3}},0,0)}
  \MOOJointRow{\{\Theta\mathbin{\Vert} C_{6}^{+}\}}{(\sqrt{3} n_{x},n_{x},n_{z})}{A}{-B}{(-\frac{P_{1}}{\sqrt{3}},P_{1},0)}{(\frac{M_{1}}{\sqrt{3}},-M_{1},0)}
  \MOOJointRow{\{\Theta\mathbin{\Vert} C_{23}^{'}\}}{(-\sqrt{3} n_{x},n_{x},-n_{z})}{A}{-B}{(\frac{P_{1}}{\sqrt{3}},P_{1},0)}{(-\frac{M_{1}}{\sqrt{3}},-M_{1},0)}
  \MOOJointRow{\{\Theta\mathbin{\Vert} C_{2x}\}}{(\sqrt{3} n_{x},n_{x},-n_{z})}{A}{-B}{(\frac{P_{1}}{\sqrt{3}},-P_{1},0)}{(-\frac{M_{1}}{\sqrt{3}},M_{1},0)}
  \MOOJointRow{\{\Theta\mathbin{\Vert} C_{22}^{'}\}}{(0,-2 n_{x},-n_{z})}{A}{-B}{(\frac{-2 P_{1}}{\sqrt{3}},0,0)}{(\frac{2 M_{1}}{\sqrt{3}},0,0)}
}
\MOOJointClass{24}{g}{\(G_{g}=\bigl\{\)\(\{E\mathbin{\Vert} E\}\)\(\bigr\}\)}{
  \MOOJointRow{\{E\mathbin{\Vert} E\}}{(n_{x},n_{y},n_{z})}{A}{B}{(P_{3},P_{2},P_{1})}{(M_{3},M_{2},M_{1})}
  \MOOJointRow{\{E\mathbin{\Vert} C_{3}^{+}\}}{(\frac{-n_{x}-\sqrt{3} n_{y}}{2},\frac{\sqrt{3} n_{x}-n_{y}}{2},n_{z})}{A}{B}{(\frac{-\sqrt{3} P_{2}-P_{3}}{2},\frac{-P_{2}+\sqrt{3} P_{3}}{2},P_{1})}{(\frac{-\sqrt{3} M_{2}-M_{3}}{2},\frac{-M_{2}+\sqrt{3} M_{3}}{2},M_{1})}
  \MOOJointRow{\{E\mathbin{\Vert} C_{3}^{-}\}}{(\frac{-n_{x}+\sqrt{3} n_{y}}{2},\frac{-\sqrt{3} n_{x}-n_{y}}{2},n_{z})}{A}{B}{(\frac{\sqrt{3} P_{2}-P_{3}}{2},\frac{-P_{2}-\sqrt{3} P_{3}}{2},P_{1})}{(\frac{\sqrt{3} M_{2}-M_{3}}{2},\frac{-M_{2}-\sqrt{3} M_{3}}{2},M_{1})}
  \MOOJointRow{\{E\mathbin{\Vert} C_{23}^{''}\}}{(\frac{n_{x}-\sqrt{3} n_{y}}{2},\frac{-\sqrt{3} n_{x}-n_{y}}{2},-n_{z})}{A}{B}{(\frac{-\sqrt{3} P_{2}+P_{3}}{2},\frac{-P_{2}-\sqrt{3} P_{3}}{2},-P_{1})}{(\frac{-\sqrt{3} M_{2}+M_{3}}{2},\frac{-M_{2}-\sqrt{3} M_{3}}{2},-M_{1})}
  \MOOJointRow{\{E\mathbin{\Vert} C_{2y}\}}{(-n_{x},n_{y},-n_{z})}{A}{B}{(-P_{3},P_{2},-P_{1})}{(-M_{3},M_{2},-M_{1})}
  \MOOJointRow{\{E\mathbin{\Vert} C_{22}^{''}\}}{(\frac{n_{x}+\sqrt{3} n_{y}}{2},\frac{\sqrt{3} n_{x}-n_{y}}{2},-n_{z})}{A}{B}{(\frac{\sqrt{3} P_{2}+P_{3}}{2},\frac{-P_{2}+\sqrt{3} P_{3}}{2},-P_{1})}{(\frac{\sqrt{3} M_{2}+M_{3}}{2},\frac{-M_{2}+\sqrt{3} M_{3}}{2},-M_{1})}
  \MOOJointRow{\{\Theta\mathbin{\Vert} C_{2z}\}}{(-n_{x},-n_{y},n_{z})}{A}{-B}{(-P_{3},-P_{2},P_{1})}{(M_{3},M_{2},-M_{1})}
  \MOOJointRow{\{\Theta\mathbin{\Vert} C_{6}^{-}\}}{(\frac{n_{x}+\sqrt{3} n_{y}}{2},\frac{-\sqrt{3} n_{x}+n_{y}}{2},n_{z})}{A}{-B}{(\frac{\sqrt{3} P_{2}+P_{3}}{2},\frac{P_{2}-\sqrt{3} P_{3}}{2},P_{1})}{(\frac{-\sqrt{3} M_{2}-M_{3}}{2},\frac{-M_{2}+\sqrt{3} M_{3}}{2},-M_{1})}
  \MOOJointRow{\{\Theta\mathbin{\Vert} C_{6}^{+}\}}{(\frac{n_{x}-\sqrt{3} n_{y}}{2},\frac{\sqrt{3} n_{x}+n_{y}}{2},n_{z})}{A}{-B}{(\frac{-\sqrt{3} P_{2}+P_{3}}{2},\frac{P_{2}+\sqrt{3} P_{3}}{2},P_{1})}{(\frac{\sqrt{3} M_{2}-M_{3}}{2},\frac{-M_{2}-\sqrt{3} M_{3}}{2},-M_{1})}
  \MOOJointRow{\{\Theta\mathbin{\Vert} C_{23}^{'}\}}{(\frac{-n_{x}+\sqrt{3} n_{y}}{2},\frac{\sqrt{3} n_{x}+n_{y}}{2},-n_{z})}{A}{-B}{(\frac{\sqrt{3} P_{2}-P_{3}}{2},\frac{P_{2}+\sqrt{3} P_{3}}{2},-P_{1})}{(\frac{-\sqrt{3} M_{2}+M_{3}}{2},\frac{-M_{2}-\sqrt{3} M_{3}}{2},M_{1})}
  \MOOJointRow{\{\Theta\mathbin{\Vert} C_{2x}\}}{(n_{x},-n_{y},-n_{z})}{A}{-B}{(P_{3},-P_{2},-P_{1})}{(-M_{3},M_{2},M_{1})}
  \MOOJointRow{\{\Theta\mathbin{\Vert} C_{22}^{'}\}}{(\frac{-n_{x}-\sqrt{3} n_{y}}{2},\frac{-\sqrt{3} n_{x}+n_{y}}{2},-n_{z})}{A}{-B}{(\frac{-\sqrt{3} P_{2}-P_{3}}{2},\frac{P_{2}-\sqrt{3} P_{3}}{2},-P_{1})}{(\frac{\sqrt{3} M_{2}+M_{3}}{2},\frac{-M_{2}+\sqrt{3} M_{3}}{2},M_{1})}
  \MOOJointRow{\{C_{2\perp}\Theta\mathbin{\Vert} E\}}{(-n_{x},-n_{y},-n_{z})}{A}{-B}{(P_{3},P_{2},P_{1})}{(-M_{3},-M_{2},-M_{1})}
  \MOOJointRow{\{C_{2\perp}\Theta\mathbin{\Vert} C_{3}^{+}\}}{(\frac{n_{x}+\sqrt{3} n_{y}}{2},\frac{-\sqrt{3} n_{x}+n_{y}}{2},-n_{z})}{A}{-B}{(\frac{-\sqrt{3} P_{2}-P_{3}}{2},\frac{-P_{2}+\sqrt{3} P_{3}}{2},P_{1})}{(\frac{\sqrt{3} M_{2}+M_{3}}{2},\frac{M_{2}-\sqrt{3} M_{3}}{2},-M_{1})}
  \MOOJointRow{\{C_{2\perp}\Theta\mathbin{\Vert} C_{3}^{-}\}}{(\frac{n_{x}-\sqrt{3} n_{y}}{2},\frac{\sqrt{3} n_{x}+n_{y}}{2},-n_{z})}{A}{-B}{(\frac{\sqrt{3} P_{2}-P_{3}}{2},\frac{-P_{2}-\sqrt{3} P_{3}}{2},P_{1})}{(\frac{-\sqrt{3} M_{2}+M_{3}}{2},\frac{M_{2}+\sqrt{3} M_{3}}{2},-M_{1})}
  \MOOJointRow{\{C_{2\perp}\Theta\mathbin{\Vert} C_{23}^{''}\}}{(\frac{-n_{x}+\sqrt{3} n_{y}}{2},\frac{\sqrt{3} n_{x}+n_{y}}{2},n_{z})}{A}{-B}{(\frac{-\sqrt{3} P_{2}+P_{3}}{2},\frac{-P_{2}-\sqrt{3} P_{3}}{2},-P_{1})}{(\frac{\sqrt{3} M_{2}-M_{3}}{2},\frac{M_{2}+\sqrt{3} M_{3}}{2},M_{1})}
  \MOOJointRow{\{C_{2\perp}\Theta\mathbin{\Vert} C_{2y}\}}{(n_{x},-n_{y},n_{z})}{A}{-B}{(-P_{3},P_{2},-P_{1})}{(M_{3},-M_{2},M_{1})}
  \MOOJointRow{\{C_{2\perp}\Theta\mathbin{\Vert} C_{22}^{''}\}}{(\frac{-n_{x}-\sqrt{3} n_{y}}{2},\frac{-\sqrt{3} n_{x}+n_{y}}{2},n_{z})}{A}{-B}{(\frac{\sqrt{3} P_{2}+P_{3}}{2},\frac{-P_{2}+\sqrt{3} P_{3}}{2},-P_{1})}{(\frac{-\sqrt{3} M_{2}-M_{3}}{2},\frac{M_{2}-\sqrt{3} M_{3}}{2},M_{1})}
  \MOOJointRow{\{C_{2\perp}\mathbin{\Vert} C_{2z}\}}{(n_{x},n_{y},-n_{z})}{A}{B}{(-P_{3},-P_{2},P_{1})}{(-M_{3},-M_{2},M_{1})}
  \MOOJointRow{\{C_{2\perp}\mathbin{\Vert} C_{6}^{-}\}}{(\frac{-n_{x}-\sqrt{3} n_{y}}{2},\frac{\sqrt{3} n_{x}-n_{y}}{2},-n_{z})}{A}{B}{(\frac{\sqrt{3} P_{2}+P_{3}}{2},\frac{P_{2}-\sqrt{3} P_{3}}{2},P_{1})}{(\frac{\sqrt{3} M_{2}+M_{3}}{2},\frac{M_{2}-\sqrt{3} M_{3}}{2},M_{1})}
  \MOOJointRow{\{C_{2\perp}\mathbin{\Vert} C_{6}^{+}\}}{(\frac{-n_{x}+\sqrt{3} n_{y}}{2},\frac{-\sqrt{3} n_{x}-n_{y}}{2},-n_{z})}{A}{B}{(\frac{-\sqrt{3} P_{2}+P_{3}}{2},\frac{P_{2}+\sqrt{3} P_{3}}{2},P_{1})}{(\frac{-\sqrt{3} M_{2}+M_{3}}{2},\frac{M_{2}+\sqrt{3} M_{3}}{2},M_{1})}
  \MOOJointRow{\{C_{2\perp}\mathbin{\Vert} C_{23}^{'}\}}{(\frac{n_{x}-\sqrt{3} n_{y}}{2},\frac{-\sqrt{3} n_{x}-n_{y}}{2},n_{z})}{A}{B}{(\frac{\sqrt{3} P_{2}-P_{3}}{2},\frac{P_{2}+\sqrt{3} P_{3}}{2},-P_{1})}{(\frac{\sqrt{3} M_{2}-M_{3}}{2},\frac{M_{2}+\sqrt{3} M_{3}}{2},-M_{1})}
  \MOOJointRow{\{C_{2\perp}\mathbin{\Vert} C_{2x}\}}{(-n_{x},n_{y},n_{z})}{A}{B}{(P_{3},-P_{2},-P_{1})}{(M_{3},-M_{2},-M_{1})}
  \MOOJointRow{\{C_{2\perp}\mathbin{\Vert} C_{22}^{'}\}}{(\frac{n_{x}+\sqrt{3} n_{y}}{2},\frac{\sqrt{3} n_{x}-n_{y}}{2},n_{z})}{A}{B}{(\frac{-\sqrt{3} P_{2}-P_{3}}{2},\frac{P_{2}-\sqrt{3} P_{3}}{2},-P_{1})}{(\frac{-\sqrt{3} M_{2}-M_{3}}{2},\frac{M_{2}-\sqrt{3} M_{3}}{2},-M_{1})}
}
\MOOJointEndTable

\MOOJointTable{Wyckoff MOOs and tensorial forms for \mbox{\texttt{177.1.2.3.L}}, \mbox{\texttt{178.1.2.3.L}}, \mbox{\texttt{179.1.2.3.L}}, \mbox{\texttt{180.1.2.3.L}}, \mbox{\texttt{181.1.2.3.L}}, \mbox{\texttt{182.1.2.3.L}}}{tab:magnetic-orientation-133,tab:moo-responses-133}
\MOOJointClass{2}{a}{\(G_{a}=\bigl\{\)\(\{E\mathbin{\Vert} E\}\),\allowbreak{} \(\{E\mathbin{\Vert} C_{3}^{+}\}\),\allowbreak{} \(\{E\mathbin{\Vert} C_{3}^{-}\}\),\allowbreak{} \(\{\Theta\mathbin{\Vert} C_{2z}\}\),\allowbreak{} \(\{\Theta\mathbin{\Vert} C_{6}^{-}\}\),\allowbreak{} \(\{\Theta\mathbin{\Vert} C_{6}^{+}\}\),\allowbreak{} \(\{C_{2\perp}\Theta\mathbin{\Vert} C_{23}^{'}\}\),\allowbreak{} \(\{C_{2\perp}\Theta\mathbin{\Vert} C_{2x}\}\),\allowbreak{} \(\{C_{2\perp}\Theta\mathbin{\Vert} C_{22}^{'}\}\),\allowbreak{} \(\{C_{2\perp}\mathbin{\Vert} C_{23}^{''}\}\),\allowbreak{} \(\{C_{2\perp}\mathbin{\Vert} C_{2y}\}\),\allowbreak{} \(\{C_{2\perp}\mathbin{\Vert} C_{22}^{''}\}\)\(\bigr\}\)}{
  \MOOJointRow{\{E\mathbin{\Vert} E\}}{(0,0,1)}{A}{0}{(0,0,0)}{(0,0,0)}
  \MOOJointRow{\{E\mathbin{\Vert} C_{23}^{'}\}}{(0,0,-1)}{A}{0}{(0,0,0)}{(0,0,0)}
}
\MOOJointClass{6}{b}{\(G_{b}=\bigl\{\)\(\{E\mathbin{\Vert} E\}\),\allowbreak{} \(\{E\mathbin{\Vert} C_{23}^{'}\}\),\allowbreak{} \(\{C_{2\perp}\mathbin{\Vert} C_{2z}\}\),\allowbreak{} \(\{C_{2\perp}\mathbin{\Vert} C_{23}^{''}\}\)\(\bigr\}\)}{
  \MOOJointRow{\{E\mathbin{\Vert} E\}}{(1,\sqrt{3},0)}{A}{B}{(0,0,0)}{(0,0,0)}
  \MOOJointRow{\{E\mathbin{\Vert} C_{3}^{+}\}}{(-2,0,0)}{A}{B}{(0,0,0)}{(0,0,0)}
  \MOOJointRow{\{E\mathbin{\Vert} C_{3}^{-}\}}{(1,-\sqrt{3},0)}{A}{B}{(0,0,0)}{(0,0,0)}
  \MOOJointRow{\{\Theta\mathbin{\Vert} C_{2z}\}}{(-1,-\sqrt{3},0)}{A}{-B}{(0,0,0)}{(0,0,0)}
  \MOOJointRow{\{\Theta\mathbin{\Vert} C_{6}^{-}\}}{(2,0,0)}{A}{-B}{(0,0,0)}{(0,0,0)}
  \MOOJointRow{\{\Theta\mathbin{\Vert} C_{6}^{+}\}}{(-1,\sqrt{3},0)}{A}{-B}{(0,0,0)}{(0,0,0)}
}
\MOOJointClass{6}{c}{\(G_{c}=\bigl\{\)\(\{E\mathbin{\Vert} E\}\),\allowbreak{} \(\{\Theta\mathbin{\Vert} C_{23}^{''}\}\),\allowbreak{} \(\{C_{2\perp}\Theta\mathbin{\Vert} C_{23}^{'}\}\),\allowbreak{} \(\{C_{2\perp}\mathbin{\Vert} C_{2z}\}\)\(\bigr\}\)}{
  \MOOJointRow{\{E\mathbin{\Vert} E\}}{(\sqrt{3},-1,0)}{A}{0}{(0,0,0)}{(0,0,M_{1})}
  \MOOJointRow{\{E\mathbin{\Vert} C_{3}^{+}\}}{(0,2,0)}{A}{0}{(0,0,0)}{(0,0,M_{1})}
  \MOOJointRow{\{E\mathbin{\Vert} C_{3}^{-}\}}{(-\sqrt{3},-1,0)}{A}{0}{(0,0,0)}{(0,0,M_{1})}
  \MOOJointRow{\{E\mathbin{\Vert} C_{23}^{'}\}}{(-\sqrt{3},1,0)}{A}{0}{(0,0,0)}{(0,0,-M_{1})}
  \MOOJointRow{\{E\mathbin{\Vert} C_{2x}\}}{(\sqrt{3},1,0)}{A}{0}{(0,0,0)}{(0,0,-M_{1})}
  \MOOJointRow{\{E\mathbin{\Vert} C_{22}^{'}\}}{(0,-2,0)}{A}{0}{(0,0,0)}{(0,0,-M_{1})}
}
\MOOJointClass{12}{d}{\(G_{d}=\bigl\{\)\(\{E\mathbin{\Vert} E\}\),\allowbreak{} \(\{C_{2\perp}\mathbin{\Vert} C_{2z}\}\)\(\bigr\}\)}{
  \MOOJointRow{\{E\mathbin{\Vert} E\}}{(n_{x},n_{y},0)}{A}{B}{(0,0,P_{1})}{(0,0,M_{1})}
  \MOOJointRow{\{E\mathbin{\Vert} C_{3}^{+}\}}{(\frac{-n_{x}-\sqrt{3} n_{y}}{2},\frac{\sqrt{3} n_{x}-n_{y}}{2},0)}{A}{B}{(0,0,P_{1})}{(0,0,M_{1})}
  \MOOJointRow{\{E\mathbin{\Vert} C_{3}^{-}\}}{(\frac{-n_{x}+\sqrt{3} n_{y}}{2},\frac{-\sqrt{3} n_{x}-n_{y}}{2},0)}{A}{B}{(0,0,P_{1})}{(0,0,M_{1})}
  \MOOJointRow{\{E\mathbin{\Vert} C_{23}^{'}\}}{(\frac{-n_{x}+\sqrt{3} n_{y}}{2},\frac{\sqrt{3} n_{x}+n_{y}}{2},0)}{A}{B}{(0,0,-P_{1})}{(0,0,-M_{1})}
  \MOOJointRow{\{E\mathbin{\Vert} C_{2x}\}}{(n_{x},-n_{y},0)}{A}{B}{(0,0,-P_{1})}{(0,0,-M_{1})}
  \MOOJointRow{\{E\mathbin{\Vert} C_{22}^{'}\}}{(\frac{-n_{x}-\sqrt{3} n_{y}}{2},\frac{-\sqrt{3} n_{x}+n_{y}}{2},0)}{A}{B}{(0,0,-P_{1})}{(0,0,-M_{1})}
  \MOOJointRow{\{\Theta\mathbin{\Vert} C_{2z}\}}{(-n_{x},-n_{y},0)}{A}{-B}{(0,0,P_{1})}{(0,0,-M_{1})}
  \MOOJointRow{\{\Theta\mathbin{\Vert} C_{6}^{-}\}}{(\frac{n_{x}+\sqrt{3} n_{y}}{2},\frac{-\sqrt{3} n_{x}+n_{y}}{2},0)}{A}{-B}{(0,0,P_{1})}{(0,0,-M_{1})}
  \MOOJointRow{\{\Theta\mathbin{\Vert} C_{6}^{+}\}}{(\frac{n_{x}-\sqrt{3} n_{y}}{2},\frac{\sqrt{3} n_{x}+n_{y}}{2},0)}{A}{-B}{(0,0,P_{1})}{(0,0,-M_{1})}
  \MOOJointRow{\{\Theta\mathbin{\Vert} C_{23}^{''}\}}{(\frac{n_{x}-\sqrt{3} n_{y}}{2},\frac{-\sqrt{3} n_{x}-n_{y}}{2},0)}{A}{-B}{(0,0,-P_{1})}{(0,0,M_{1})}
  \MOOJointRow{\{\Theta\mathbin{\Vert} C_{2y}\}}{(-n_{x},n_{y},0)}{A}{-B}{(0,0,-P_{1})}{(0,0,M_{1})}
  \MOOJointRow{\{\Theta\mathbin{\Vert} C_{22}^{''}\}}{(\frac{n_{x}+\sqrt{3} n_{y}}{2},\frac{\sqrt{3} n_{x}-n_{y}}{2},0)}{A}{-B}{(0,0,-P_{1})}{(0,0,M_{1})}
}
\MOOJointClass{12}{e}{\(G_{e}=\bigl\{\)\(\{E\mathbin{\Vert} E\}\),\allowbreak{} \(\{C_{2\perp}\Theta\mathbin{\Vert} C_{23}^{'}\}\)\(\bigr\}\)}{
  \MOOJointRow{\{E\mathbin{\Vert} E\}}{(\sqrt{3} n_{x},-n_{x},n_{z})}{A}{0}{(\frac{P_{1}}{\sqrt{3}},P_{1},0)}{(-\sqrt{3} M_{2},M_{2},M_{1})}
  \MOOJointRow{\{E\mathbin{\Vert} C_{3}^{+}\}}{(0,2 n_{x},n_{z})}{A}{0}{(\frac{-2 P_{1}}{\sqrt{3}},0,0)}{(0,-2 M_{2},M_{1})}
  \MOOJointRow{\{E\mathbin{\Vert} C_{3}^{-}\}}{(-\sqrt{3} n_{x},-n_{x},n_{z})}{A}{0}{(\frac{P_{1}}{\sqrt{3}},-P_{1},0)}{(\sqrt{3} M_{2},M_{2},M_{1})}
  \MOOJointRow{\{E\mathbin{\Vert} C_{23}^{'}\}}{(-\sqrt{3} n_{x},n_{x},-n_{z})}{A}{0}{(\frac{P_{1}}{\sqrt{3}},P_{1},0)}{(\sqrt{3} M_{2},-M_{2},-M_{1})}
  \MOOJointRow{\{E\mathbin{\Vert} C_{2x}\}}{(\sqrt{3} n_{x},n_{x},-n_{z})}{A}{0}{(\frac{P_{1}}{\sqrt{3}},-P_{1},0)}{(-\sqrt{3} M_{2},-M_{2},-M_{1})}
  \MOOJointRow{\{E\mathbin{\Vert} C_{22}^{'}\}}{(0,-2 n_{x},-n_{z})}{A}{0}{(\frac{-2 P_{1}}{\sqrt{3}},0,0)}{(0,2 M_{2},-M_{1})}
  \MOOJointRow{\{\Theta\mathbin{\Vert} C_{2z}\}}{(-\sqrt{3} n_{x},n_{x},n_{z})}{A}{0}{(-\frac{P_{1}}{\sqrt{3}},-P_{1},0)}{(-\sqrt{3} M_{2},M_{2},-M_{1})}
  \MOOJointRow{\{\Theta\mathbin{\Vert} C_{6}^{-}\}}{(0,-2 n_{x},n_{z})}{A}{0}{(\frac{2 P_{1}}{\sqrt{3}},0,0)}{(0,-2 M_{2},-M_{1})}
  \MOOJointRow{\{\Theta\mathbin{\Vert} C_{6}^{+}\}}{(\sqrt{3} n_{x},n_{x},n_{z})}{A}{0}{(-\frac{P_{1}}{\sqrt{3}},P_{1},0)}{(\sqrt{3} M_{2},M_{2},-M_{1})}
  \MOOJointRow{\{\Theta\mathbin{\Vert} C_{23}^{''}\}}{(\sqrt{3} n_{x},-n_{x},-n_{z})}{A}{0}{(-\frac{P_{1}}{\sqrt{3}},-P_{1},0)}{(\sqrt{3} M_{2},-M_{2},M_{1})}
  \MOOJointRow{\{\Theta\mathbin{\Vert} C_{2y}\}}{(-\sqrt{3} n_{x},-n_{x},-n_{z})}{A}{0}{(-\frac{P_{1}}{\sqrt{3}},P_{1},0)}{(-\sqrt{3} M_{2},-M_{2},M_{1})}
  \MOOJointRow{\{\Theta\mathbin{\Vert} C_{22}^{''}\}}{(0,2 n_{x},-n_{z})}{A}{0}{(\frac{2 P_{1}}{\sqrt{3}},0,0)}{(0,2 M_{2},M_{1})}
}
\MOOJointClass{12}{f}{\(G_{f}=\bigl\{\)\(\{E\mathbin{\Vert} E\}\),\allowbreak{} \(\{C_{2\perp}\mathbin{\Vert} C_{23}^{''}\}\)\(\bigr\}\)}{
  \MOOJointRow{\{E\mathbin{\Vert} E\}}{(n_{x},\sqrt{3} n_{x},n_{z})}{A}{B}{(-\sqrt{3} P_{1},P_{1},0)}{(-\sqrt{3} M_{1},M_{1},0)}
  \MOOJointRow{\{E\mathbin{\Vert} C_{3}^{+}\}}{(-2 n_{x},0,n_{z})}{A}{B}{(0,-2 P_{1},0)}{(0,-2 M_{1},0)}
  \MOOJointRow{\{E\mathbin{\Vert} C_{3}^{-}\}}{(n_{x},-\sqrt{3} n_{x},n_{z})}{A}{B}{(\sqrt{3} P_{1},P_{1},0)}{(\sqrt{3} M_{1},M_{1},0)}
  \MOOJointRow{\{E\mathbin{\Vert} C_{23}^{'}\}}{(n_{x},\sqrt{3} n_{x},-n_{z})}{A}{B}{(\sqrt{3} P_{1},-P_{1},0)}{(\sqrt{3} M_{1},-M_{1},0)}
  \MOOJointRow{\{E\mathbin{\Vert} C_{2x}\}}{(n_{x},-\sqrt{3} n_{x},-n_{z})}{A}{B}{(-\sqrt{3} P_{1},-P_{1},0)}{(-\sqrt{3} M_{1},-M_{1},0)}
  \MOOJointRow{\{E\mathbin{\Vert} C_{22}^{'}\}}{(-2 n_{x},0,-n_{z})}{A}{B}{(0,2 P_{1},0)}{(0,2 M_{1},0)}
  \MOOJointRow{\{\Theta\mathbin{\Vert} C_{2z}\}}{(-n_{x},-\sqrt{3} n_{x},n_{z})}{A}{-B}{(\sqrt{3} P_{1},-P_{1},0)}{(-\sqrt{3} M_{1},M_{1},0)}
  \MOOJointRow{\{\Theta\mathbin{\Vert} C_{6}^{-}\}}{(2 n_{x},0,n_{z})}{A}{-B}{(0,2 P_{1},0)}{(0,-2 M_{1},0)}
  \MOOJointRow{\{\Theta\mathbin{\Vert} C_{6}^{+}\}}{(-n_{x},\sqrt{3} n_{x},n_{z})}{A}{-B}{(-\sqrt{3} P_{1},-P_{1},0)}{(\sqrt{3} M_{1},M_{1},0)}
  \MOOJointRow{\{\Theta\mathbin{\Vert} C_{23}^{''}\}}{(-n_{x},-\sqrt{3} n_{x},-n_{z})}{A}{-B}{(-\sqrt{3} P_{1},P_{1},0)}{(\sqrt{3} M_{1},-M_{1},0)}
  \MOOJointRow{\{\Theta\mathbin{\Vert} C_{2y}\}}{(-n_{x},\sqrt{3} n_{x},-n_{z})}{A}{-B}{(\sqrt{3} P_{1},P_{1},0)}{(-\sqrt{3} M_{1},-M_{1},0)}
  \MOOJointRow{\{\Theta\mathbin{\Vert} C_{22}^{''}\}}{(2 n_{x},0,-n_{z})}{A}{-B}{(0,-2 P_{1},0)}{(0,2 M_{1},0)}
}
\MOOJointClass{24}{g}{\(G_{g}=\bigl\{\)\(\{E\mathbin{\Vert} E\}\)\(\bigr\}\)}{
  \MOOJointRow{\{E\mathbin{\Vert} E\}}{(n_{x},n_{y},n_{z})}{A}{B}{(P_{3},P_{2},P_{1})}{(M_{3},M_{2},M_{1})}
  \MOOJointRow{\{E\mathbin{\Vert} C_{3}^{+}\}}{(\frac{-n_{x}-\sqrt{3} n_{y}}{2},\frac{\sqrt{3} n_{x}-n_{y}}{2},n_{z})}{A}{B}{(\frac{-\sqrt{3} P_{2}-P_{3}}{2},\frac{-P_{2}+\sqrt{3} P_{3}}{2},P_{1})}{(\frac{-\sqrt{3} M_{2}-M_{3}}{2},\frac{-M_{2}+\sqrt{3} M_{3}}{2},M_{1})}
  \MOOJointRow{\{E\mathbin{\Vert} C_{3}^{-}\}}{(\frac{-n_{x}+\sqrt{3} n_{y}}{2},\frac{-\sqrt{3} n_{x}-n_{y}}{2},n_{z})}{A}{B}{(\frac{\sqrt{3} P_{2}-P_{3}}{2},\frac{-P_{2}-\sqrt{3} P_{3}}{2},P_{1})}{(\frac{\sqrt{3} M_{2}-M_{3}}{2},\frac{-M_{2}-\sqrt{3} M_{3}}{2},M_{1})}
  \MOOJointRow{\{E\mathbin{\Vert} C_{23}^{'}\}}{(\frac{-n_{x}+\sqrt{3} n_{y}}{2},\frac{\sqrt{3} n_{x}+n_{y}}{2},-n_{z})}{A}{B}{(\frac{\sqrt{3} P_{2}-P_{3}}{2},\frac{P_{2}+\sqrt{3} P_{3}}{2},-P_{1})}{(\frac{\sqrt{3} M_{2}-M_{3}}{2},\frac{M_{2}+\sqrt{3} M_{3}}{2},-M_{1})}
  \MOOJointRow{\{E\mathbin{\Vert} C_{2x}\}}{(n_{x},-n_{y},-n_{z})}{A}{B}{(P_{3},-P_{2},-P_{1})}{(M_{3},-M_{2},-M_{1})}
  \MOOJointRow{\{E\mathbin{\Vert} C_{22}^{'}\}}{(\frac{-n_{x}-\sqrt{3} n_{y}}{2},\frac{-\sqrt{3} n_{x}+n_{y}}{2},-n_{z})}{A}{B}{(\frac{-\sqrt{3} P_{2}-P_{3}}{2},\frac{P_{2}-\sqrt{3} P_{3}}{2},-P_{1})}{(\frac{-\sqrt{3} M_{2}-M_{3}}{2},\frac{M_{2}-\sqrt{3} M_{3}}{2},-M_{1})}
  \MOOJointRow{\{\Theta\mathbin{\Vert} C_{2z}\}}{(-n_{x},-n_{y},n_{z})}{A}{-B}{(-P_{3},-P_{2},P_{1})}{(M_{3},M_{2},-M_{1})}
  \MOOJointRow{\{\Theta\mathbin{\Vert} C_{6}^{-}\}}{(\frac{n_{x}+\sqrt{3} n_{y}}{2},\frac{-\sqrt{3} n_{x}+n_{y}}{2},n_{z})}{A}{-B}{(\frac{\sqrt{3} P_{2}+P_{3}}{2},\frac{P_{2}-\sqrt{3} P_{3}}{2},P_{1})}{(\frac{-\sqrt{3} M_{2}-M_{3}}{2},\frac{-M_{2}+\sqrt{3} M_{3}}{2},-M_{1})}
  \MOOJointRow{\{\Theta\mathbin{\Vert} C_{6}^{+}\}}{(\frac{n_{x}-\sqrt{3} n_{y}}{2},\frac{\sqrt{3} n_{x}+n_{y}}{2},n_{z})}{A}{-B}{(\frac{-\sqrt{3} P_{2}+P_{3}}{2},\frac{P_{2}+\sqrt{3} P_{3}}{2},P_{1})}{(\frac{\sqrt{3} M_{2}-M_{3}}{2},\frac{-M_{2}-\sqrt{3} M_{3}}{2},-M_{1})}
  \MOOJointRow{\{\Theta\mathbin{\Vert} C_{23}^{''}\}}{(\frac{n_{x}-\sqrt{3} n_{y}}{2},\frac{-\sqrt{3} n_{x}-n_{y}}{2},-n_{z})}{A}{-B}{(\frac{-\sqrt{3} P_{2}+P_{3}}{2},\frac{-P_{2}-\sqrt{3} P_{3}}{2},-P_{1})}{(\frac{\sqrt{3} M_{2}-M_{3}}{2},\frac{M_{2}+\sqrt{3} M_{3}}{2},M_{1})}
  \MOOJointRow{\{\Theta\mathbin{\Vert} C_{2y}\}}{(-n_{x},n_{y},-n_{z})}{A}{-B}{(-P_{3},P_{2},-P_{1})}{(M_{3},-M_{2},M_{1})}
  \MOOJointRow{\{\Theta\mathbin{\Vert} C_{22}^{''}\}}{(\frac{n_{x}+\sqrt{3} n_{y}}{2},\frac{\sqrt{3} n_{x}-n_{y}}{2},-n_{z})}{A}{-B}{(\frac{\sqrt{3} P_{2}+P_{3}}{2},\frac{-P_{2}+\sqrt{3} P_{3}}{2},-P_{1})}{(\frac{-\sqrt{3} M_{2}-M_{3}}{2},\frac{M_{2}-\sqrt{3} M_{3}}{2},M_{1})}
  \MOOJointRow{\{C_{2\perp}\Theta\mathbin{\Vert} E\}}{(-n_{x},-n_{y},-n_{z})}{A}{-B}{(P_{3},P_{2},P_{1})}{(-M_{3},-M_{2},-M_{1})}
  \MOOJointRow{\{C_{2\perp}\Theta\mathbin{\Vert} C_{3}^{+}\}}{(\frac{n_{x}+\sqrt{3} n_{y}}{2},\frac{-\sqrt{3} n_{x}+n_{y}}{2},-n_{z})}{A}{-B}{(\frac{-\sqrt{3} P_{2}-P_{3}}{2},\frac{-P_{2}+\sqrt{3} P_{3}}{2},P_{1})}{(\frac{\sqrt{3} M_{2}+M_{3}}{2},\frac{M_{2}-\sqrt{3} M_{3}}{2},-M_{1})}
  \MOOJointRow{\{C_{2\perp}\Theta\mathbin{\Vert} C_{3}^{-}\}}{(\frac{n_{x}-\sqrt{3} n_{y}}{2},\frac{\sqrt{3} n_{x}+n_{y}}{2},-n_{z})}{A}{-B}{(\frac{\sqrt{3} P_{2}-P_{3}}{2},\frac{-P_{2}-\sqrt{3} P_{3}}{2},P_{1})}{(\frac{-\sqrt{3} M_{2}+M_{3}}{2},\frac{M_{2}+\sqrt{3} M_{3}}{2},-M_{1})}
  \MOOJointRow{\{C_{2\perp}\Theta\mathbin{\Vert} C_{23}^{'}\}}{(\frac{n_{x}-\sqrt{3} n_{y}}{2},\frac{-\sqrt{3} n_{x}-n_{y}}{2},n_{z})}{A}{-B}{(\frac{\sqrt{3} P_{2}-P_{3}}{2},\frac{P_{2}+\sqrt{3} P_{3}}{2},-P_{1})}{(\frac{-\sqrt{3} M_{2}+M_{3}}{2},\frac{-M_{2}-\sqrt{3} M_{3}}{2},M_{1})}
  \MOOJointRow{\{C_{2\perp}\Theta\mathbin{\Vert} C_{2x}\}}{(-n_{x},n_{y},n_{z})}{A}{-B}{(P_{3},-P_{2},-P_{1})}{(-M_{3},M_{2},M_{1})}
  \MOOJointRow{\{C_{2\perp}\Theta\mathbin{\Vert} C_{22}^{'}\}}{(\frac{n_{x}+\sqrt{3} n_{y}}{2},\frac{\sqrt{3} n_{x}-n_{y}}{2},n_{z})}{A}{-B}{(\frac{-\sqrt{3} P_{2}-P_{3}}{2},\frac{P_{2}-\sqrt{3} P_{3}}{2},-P_{1})}{(\frac{\sqrt{3} M_{2}+M_{3}}{2},\frac{-M_{2}+\sqrt{3} M_{3}}{2},M_{1})}
  \MOOJointRow{\{C_{2\perp}\mathbin{\Vert} C_{2z}\}}{(n_{x},n_{y},-n_{z})}{A}{B}{(-P_{3},-P_{2},P_{1})}{(-M_{3},-M_{2},M_{1})}
  \MOOJointRow{\{C_{2\perp}\mathbin{\Vert} C_{6}^{-}\}}{(\frac{-n_{x}-\sqrt{3} n_{y}}{2},\frac{\sqrt{3} n_{x}-n_{y}}{2},-n_{z})}{A}{B}{(\frac{\sqrt{3} P_{2}+P_{3}}{2},\frac{P_{2}-\sqrt{3} P_{3}}{2},P_{1})}{(\frac{\sqrt{3} M_{2}+M_{3}}{2},\frac{M_{2}-\sqrt{3} M_{3}}{2},M_{1})}
  \MOOJointRow{\{C_{2\perp}\mathbin{\Vert} C_{6}^{+}\}}{(\frac{-n_{x}+\sqrt{3} n_{y}}{2},\frac{-\sqrt{3} n_{x}-n_{y}}{2},-n_{z})}{A}{B}{(\frac{-\sqrt{3} P_{2}+P_{3}}{2},\frac{P_{2}+\sqrt{3} P_{3}}{2},P_{1})}{(\frac{-\sqrt{3} M_{2}+M_{3}}{2},\frac{M_{2}+\sqrt{3} M_{3}}{2},M_{1})}
  \MOOJointRow{\{C_{2\perp}\mathbin{\Vert} C_{23}^{''}\}}{(\frac{-n_{x}+\sqrt{3} n_{y}}{2},\frac{\sqrt{3} n_{x}+n_{y}}{2},n_{z})}{A}{B}{(\frac{-\sqrt{3} P_{2}+P_{3}}{2},\frac{-P_{2}-\sqrt{3} P_{3}}{2},-P_{1})}{(\frac{-\sqrt{3} M_{2}+M_{3}}{2},\frac{-M_{2}-\sqrt{3} M_{3}}{2},-M_{1})}
  \MOOJointRow{\{C_{2\perp}\mathbin{\Vert} C_{2y}\}}{(n_{x},-n_{y},n_{z})}{A}{B}{(-P_{3},P_{2},-P_{1})}{(-M_{3},M_{2},-M_{1})}
  \MOOJointRow{\{C_{2\perp}\mathbin{\Vert} C_{22}^{''}\}}{(\frac{-n_{x}-\sqrt{3} n_{y}}{2},\frac{-\sqrt{3} n_{x}+n_{y}}{2},n_{z})}{A}{B}{(\frac{\sqrt{3} P_{2}+P_{3}}{2},\frac{-P_{2}+\sqrt{3} P_{3}}{2},-P_{1})}{(\frac{\sqrt{3} M_{2}+M_{3}}{2},\frac{-M_{2}+\sqrt{3} M_{3}}{2},-M_{1})}
}
\MOOJointEndTable

\MOOJointTable{Wyckoff MOOs and tensorial forms for \mbox{\texttt{177.2.1.1.L}}, \mbox{\texttt{177.2.1.2.L}}, \mbox{\texttt{180.2.1.1.L}}, \mbox{\texttt{180.2.1.2.L}}, \mbox{\texttt{181.2.1.1.L}}, \mbox{\texttt{181.2.1.2.L}}}{tab:magnetic-orientation-134,tab:moo-responses-134}
\MOOJointClass{2}{a}{\(G_{a}=\bigl\{\)\(\{E\mathbin{\Vert} E\}\),\allowbreak{} \(\{E\mathbin{\Vert} C_{3}^{+}\}\),\allowbreak{} \(\{E\mathbin{\Vert} C_{3}^{-}\}\),\allowbreak{} \(\{E\mathbin{\Vert} C_{2z}\}\),\allowbreak{} \(\{E\mathbin{\Vert} C_{6}^{-}\}\),\allowbreak{} \(\{E\mathbin{\Vert} C_{6}^{+}\}\),\allowbreak{} \(\{\Theta\mathbin{\Vert} E\}\),\allowbreak{} \(\{\Theta\mathbin{\Vert} C_{3}^{+}\}\),\allowbreak{} \(\{\Theta\mathbin{\Vert} C_{3}^{-}\}\),\allowbreak{} \(\{\Theta\mathbin{\Vert} C_{2z}\}\),\allowbreak{} \(\{\Theta\mathbin{\Vert} C_{6}^{-}\}\),\allowbreak{} \(\{\Theta\mathbin{\Vert} C_{6}^{+}\}\),\allowbreak{} \(\{C_{2\perp}\Theta\mathbin{\Vert} C_{23}^{''}\}\),\allowbreak{} \(\{C_{2\perp}\Theta\mathbin{\Vert} C_{2y}\}\),\allowbreak{} \(\{C_{2\perp}\Theta\mathbin{\Vert} C_{22}^{''}\}\),\allowbreak{} \(\{C_{2\perp}\Theta\mathbin{\Vert} C_{23}^{'}\}\),\allowbreak{} \(\{C_{2\perp}\Theta\mathbin{\Vert} C_{2x}\}\),\allowbreak{} \(\{C_{2\perp}\Theta\mathbin{\Vert} C_{22}^{'}\}\),\allowbreak{} \(\{C_{2\perp}\mathbin{\Vert} C_{23}^{''}\}\),\allowbreak{} \(\{C_{2\perp}\mathbin{\Vert} C_{2y}\}\),\allowbreak{} \(\{C_{2\perp}\mathbin{\Vert} C_{22}^{''}\}\),\allowbreak{} \(\{C_{2\perp}\mathbin{\Vert} C_{23}^{'}\}\),\allowbreak{} \(\{C_{2\perp}\mathbin{\Vert} C_{2x}\}\),\allowbreak{} \(\{C_{2\perp}\mathbin{\Vert} C_{22}^{'}\}\)\(\bigr\}\)}{
  \MOOJointRow{\{E\mathbin{\Vert} E\}}{(0,0,1)}{A}{0}{(0,0,0)}{(0,0,0)}
  \MOOJointRow{\{E\mathbin{\Vert} C_{23}^{''}\}}{(0,0,-1)}{A}{0}{(0,0,0)}{(0,0,0)}
}
\MOOJointClass{6}{b}{\(G_{b}=\bigl\{\)\(\{E\mathbin{\Vert} E\}\),\allowbreak{} \(\{E\mathbin{\Vert} C_{23}^{''}\}\),\allowbreak{} \(\{\Theta\mathbin{\Vert} E\}\),\allowbreak{} \(\{\Theta\mathbin{\Vert} C_{23}^{''}\}\),\allowbreak{} \(\{C_{2\perp}\Theta\mathbin{\Vert} C_{2z}\}\),\allowbreak{} \(\{C_{2\perp}\Theta\mathbin{\Vert} C_{23}^{'}\}\),\allowbreak{} \(\{C_{2\perp}\mathbin{\Vert} C_{2z}\}\),\allowbreak{} \(\{C_{2\perp}\mathbin{\Vert} C_{23}^{'}\}\)\(\bigr\}\)}{
  \MOOJointRow{\{E\mathbin{\Vert} E\}}{(\sqrt{3},-1,0)}{A}{0}{(0,0,0)}{(0,0,0)}
  \MOOJointRow{\{E\mathbin{\Vert} C_{3}^{+}\}}{(0,2,0)}{A}{0}{(0,0,0)}{(0,0,0)}
  \MOOJointRow{\{E\mathbin{\Vert} C_{3}^{-}\}}{(-\sqrt{3},-1,0)}{A}{0}{(0,0,0)}{(0,0,0)}
  \MOOJointRow{\{E\mathbin{\Vert} C_{2z}\}}{(-\sqrt{3},1,0)}{A}{0}{(0,0,0)}{(0,0,0)}
  \MOOJointRow{\{E\mathbin{\Vert} C_{6}^{-}\}}{(0,-2,0)}{A}{0}{(0,0,0)}{(0,0,0)}
  \MOOJointRow{\{E\mathbin{\Vert} C_{6}^{+}\}}{(\sqrt{3},1,0)}{A}{0}{(0,0,0)}{(0,0,0)}
}
\MOOJointClass{6}{c}{\(G_{c}=\bigl\{\)\(\{E\mathbin{\Vert} E\}\),\allowbreak{} \(\{E\mathbin{\Vert} C_{23}^{'}\}\),\allowbreak{} \(\{\Theta\mathbin{\Vert} E\}\),\allowbreak{} \(\{\Theta\mathbin{\Vert} C_{23}^{'}\}\),\allowbreak{} \(\{C_{2\perp}\Theta\mathbin{\Vert} C_{2z}\}\),\allowbreak{} \(\{C_{2\perp}\Theta\mathbin{\Vert} C_{23}^{''}\}\),\allowbreak{} \(\{C_{2\perp}\mathbin{\Vert} C_{2z}\}\),\allowbreak{} \(\{C_{2\perp}\mathbin{\Vert} C_{23}^{''}\}\)\(\bigr\}\)}{
  \MOOJointRow{\{E\mathbin{\Vert} E\}}{(1,\sqrt{3},0)}{A}{0}{(0,0,0)}{(0,0,0)}
  \MOOJointRow{\{E\mathbin{\Vert} C_{3}^{+}\}}{(-2,0,0)}{A}{0}{(0,0,0)}{(0,0,0)}
  \MOOJointRow{\{E\mathbin{\Vert} C_{3}^{-}\}}{(1,-\sqrt{3},0)}{A}{0}{(0,0,0)}{(0,0,0)}
  \MOOJointRow{\{E\mathbin{\Vert} C_{2z}\}}{(-1,-\sqrt{3},0)}{A}{0}{(0,0,0)}{(0,0,0)}
  \MOOJointRow{\{E\mathbin{\Vert} C_{6}^{-}\}}{(2,0,0)}{A}{0}{(0,0,0)}{(0,0,0)}
  \MOOJointRow{\{E\mathbin{\Vert} C_{6}^{+}\}}{(-1,\sqrt{3},0)}{A}{0}{(0,0,0)}{(0,0,0)}
}
\MOOJointClass{12}{d}{\(G_{d}=\bigl\{\)\(\{E\mathbin{\Vert} E\}\),\allowbreak{} \(\{\Theta\mathbin{\Vert} E\}\),\allowbreak{} \(\{C_{2\perp}\Theta\mathbin{\Vert} C_{2z}\}\),\allowbreak{} \(\{C_{2\perp}\mathbin{\Vert} C_{2z}\}\)\(\bigr\}\)}{
  \MOOJointRow{\{E\mathbin{\Vert} E\}}{(n_{x},n_{y},0)}{A}{0}{(0,0,P_{1})}{(0,0,0)}
  \MOOJointRow{\{E\mathbin{\Vert} C_{3}^{+}\}}{(\frac{-n_{x}-\sqrt{3} n_{y}}{2},\frac{\sqrt{3} n_{x}-n_{y}}{2},0)}{A}{0}{(0,0,P_{1})}{(0,0,0)}
  \MOOJointRow{\{E\mathbin{\Vert} C_{3}^{-}\}}{(\frac{-n_{x}+\sqrt{3} n_{y}}{2},\frac{-\sqrt{3} n_{x}-n_{y}}{2},0)}{A}{0}{(0,0,P_{1})}{(0,0,0)}
  \MOOJointRow{\{E\mathbin{\Vert} C_{2z}\}}{(-n_{x},-n_{y},0)}{A}{0}{(0,0,P_{1})}{(0,0,0)}
  \MOOJointRow{\{E\mathbin{\Vert} C_{6}^{-}\}}{(\frac{n_{x}+\sqrt{3} n_{y}}{2},\frac{-\sqrt{3} n_{x}+n_{y}}{2},0)}{A}{0}{(0,0,P_{1})}{(0,0,0)}
  \MOOJointRow{\{E\mathbin{\Vert} C_{6}^{+}\}}{(\frac{n_{x}-\sqrt{3} n_{y}}{2},\frac{\sqrt{3} n_{x}+n_{y}}{2},0)}{A}{0}{(0,0,P_{1})}{(0,0,0)}
  \MOOJointRow{\{E\mathbin{\Vert} C_{23}^{''}\}}{(\frac{n_{x}-\sqrt{3} n_{y}}{2},\frac{-\sqrt{3} n_{x}-n_{y}}{2},0)}{A}{0}{(0,0,-P_{1})}{(0,0,0)}
  \MOOJointRow{\{E\mathbin{\Vert} C_{2y}\}}{(-n_{x},n_{y},0)}{A}{0}{(0,0,-P_{1})}{(0,0,0)}
  \MOOJointRow{\{E\mathbin{\Vert} C_{22}^{''}\}}{(\frac{n_{x}+\sqrt{3} n_{y}}{2},\frac{\sqrt{3} n_{x}-n_{y}}{2},0)}{A}{0}{(0,0,-P_{1})}{(0,0,0)}
  \MOOJointRow{\{E\mathbin{\Vert} C_{23}^{'}\}}{(\frac{-n_{x}+\sqrt{3} n_{y}}{2},\frac{\sqrt{3} n_{x}+n_{y}}{2},0)}{A}{0}{(0,0,-P_{1})}{(0,0,0)}
  \MOOJointRow{\{E\mathbin{\Vert} C_{2x}\}}{(n_{x},-n_{y},0)}{A}{0}{(0,0,-P_{1})}{(0,0,0)}
  \MOOJointRow{\{E\mathbin{\Vert} C_{22}^{'}\}}{(\frac{-n_{x}-\sqrt{3} n_{y}}{2},\frac{-\sqrt{3} n_{x}+n_{y}}{2},0)}{A}{0}{(0,0,-P_{1})}{(0,0,0)}
}
\MOOJointClass{12}{e}{\(G_{e}=\bigl\{\)\(\{E\mathbin{\Vert} E\}\),\allowbreak{} \(\{\Theta\mathbin{\Vert} E\}\),\allowbreak{} \(\{C_{2\perp}\Theta\mathbin{\Vert} C_{23}^{''}\}\),\allowbreak{} \(\{C_{2\perp}\mathbin{\Vert} C_{23}^{''}\}\)\(\bigr\}\)}{
  \MOOJointRow{\{E\mathbin{\Vert} E\}}{(n_{x},\sqrt{3} n_{x},n_{z})}{A}{0}{(-\sqrt{3} P_{1},P_{1},0)}{(0,0,0)}
  \MOOJointRow{\{E\mathbin{\Vert} C_{3}^{+}\}}{(-2 n_{x},0,n_{z})}{A}{0}{(0,-2 P_{1},0)}{(0,0,0)}
  \MOOJointRow{\{E\mathbin{\Vert} C_{3}^{-}\}}{(n_{x},-\sqrt{3} n_{x},n_{z})}{A}{0}{(\sqrt{3} P_{1},P_{1},0)}{(0,0,0)}
  \MOOJointRow{\{E\mathbin{\Vert} C_{2z}\}}{(-n_{x},-\sqrt{3} n_{x},n_{z})}{A}{0}{(\sqrt{3} P_{1},-P_{1},0)}{(0,0,0)}
  \MOOJointRow{\{E\mathbin{\Vert} C_{6}^{-}\}}{(2 n_{x},0,n_{z})}{A}{0}{(0,2 P_{1},0)}{(0,0,0)}
  \MOOJointRow{\{E\mathbin{\Vert} C_{6}^{+}\}}{(-n_{x},\sqrt{3} n_{x},n_{z})}{A}{0}{(-\sqrt{3} P_{1},-P_{1},0)}{(0,0,0)}
  \MOOJointRow{\{E\mathbin{\Vert} C_{23}^{''}\}}{(-n_{x},-\sqrt{3} n_{x},-n_{z})}{A}{0}{(-\sqrt{3} P_{1},P_{1},0)}{(0,0,0)}
  \MOOJointRow{\{E\mathbin{\Vert} C_{2y}\}}{(-n_{x},\sqrt{3} n_{x},-n_{z})}{A}{0}{(\sqrt{3} P_{1},P_{1},0)}{(0,0,0)}
  \MOOJointRow{\{E\mathbin{\Vert} C_{22}^{''}\}}{(2 n_{x},0,-n_{z})}{A}{0}{(0,-2 P_{1},0)}{(0,0,0)}
  \MOOJointRow{\{E\mathbin{\Vert} C_{23}^{'}\}}{(n_{x},\sqrt{3} n_{x},-n_{z})}{A}{0}{(\sqrt{3} P_{1},-P_{1},0)}{(0,0,0)}
  \MOOJointRow{\{E\mathbin{\Vert} C_{2x}\}}{(n_{x},-\sqrt{3} n_{x},-n_{z})}{A}{0}{(-\sqrt{3} P_{1},-P_{1},0)}{(0,0,0)}
  \MOOJointRow{\{E\mathbin{\Vert} C_{22}^{'}\}}{(-2 n_{x},0,-n_{z})}{A}{0}{(0,2 P_{1},0)}{(0,0,0)}
}
\MOOJointClass{12}{f}{\(G_{f}=\bigl\{\)\(\{E\mathbin{\Vert} E\}\),\allowbreak{} \(\{\Theta\mathbin{\Vert} E\}\),\allowbreak{} \(\{C_{2\perp}\Theta\mathbin{\Vert} C_{23}^{'}\}\),\allowbreak{} \(\{C_{2\perp}\mathbin{\Vert} C_{23}^{'}\}\)\(\bigr\}\)}{
  \MOOJointRow{\{E\mathbin{\Vert} E\}}{(\sqrt{3} n_{x},-n_{x},n_{z})}{A}{0}{(\frac{P_{1}}{\sqrt{3}},P_{1},0)}{(0,0,0)}
  \MOOJointRow{\{E\mathbin{\Vert} C_{3}^{+}\}}{(0,2 n_{x},n_{z})}{A}{0}{(\frac{-2 P_{1}}{\sqrt{3}},0,0)}{(0,0,0)}
  \MOOJointRow{\{E\mathbin{\Vert} C_{3}^{-}\}}{(-\sqrt{3} n_{x},-n_{x},n_{z})}{A}{0}{(\frac{P_{1}}{\sqrt{3}},-P_{1},0)}{(0,0,0)}
  \MOOJointRow{\{E\mathbin{\Vert} C_{2z}\}}{(-\sqrt{3} n_{x},n_{x},n_{z})}{A}{0}{(-\frac{P_{1}}{\sqrt{3}},-P_{1},0)}{(0,0,0)}
  \MOOJointRow{\{E\mathbin{\Vert} C_{6}^{-}\}}{(0,-2 n_{x},n_{z})}{A}{0}{(\frac{2 P_{1}}{\sqrt{3}},0,0)}{(0,0,0)}
  \MOOJointRow{\{E\mathbin{\Vert} C_{6}^{+}\}}{(\sqrt{3} n_{x},n_{x},n_{z})}{A}{0}{(-\frac{P_{1}}{\sqrt{3}},P_{1},0)}{(0,0,0)}
  \MOOJointRow{\{E\mathbin{\Vert} C_{23}^{''}\}}{(\sqrt{3} n_{x},-n_{x},-n_{z})}{A}{0}{(-\frac{P_{1}}{\sqrt{3}},-P_{1},0)}{(0,0,0)}
  \MOOJointRow{\{E\mathbin{\Vert} C_{2y}\}}{(-\sqrt{3} n_{x},-n_{x},-n_{z})}{A}{0}{(-\frac{P_{1}}{\sqrt{3}},P_{1},0)}{(0,0,0)}
  \MOOJointRow{\{E\mathbin{\Vert} C_{22}^{''}\}}{(0,2 n_{x},-n_{z})}{A}{0}{(\frac{2 P_{1}}{\sqrt{3}},0,0)}{(0,0,0)}
  \MOOJointRow{\{E\mathbin{\Vert} C_{23}^{'}\}}{(-\sqrt{3} n_{x},n_{x},-n_{z})}{A}{0}{(\frac{P_{1}}{\sqrt{3}},P_{1},0)}{(0,0,0)}
  \MOOJointRow{\{E\mathbin{\Vert} C_{2x}\}}{(\sqrt{3} n_{x},n_{x},-n_{z})}{A}{0}{(\frac{P_{1}}{\sqrt{3}},-P_{1},0)}{(0,0,0)}
  \MOOJointRow{\{E\mathbin{\Vert} C_{22}^{'}\}}{(0,-2 n_{x},-n_{z})}{A}{0}{(\frac{-2 P_{1}}{\sqrt{3}},0,0)}{(0,0,0)}
}
\MOOJointClass{24}{g}{\(G_{g}=\bigl\{\)\(\{E\mathbin{\Vert} E\}\),\allowbreak{} \(\{\Theta\mathbin{\Vert} E\}\)\(\bigr\}\)}{
  \MOOJointRow{\{E\mathbin{\Vert} E\}}{(n_{x},n_{y},n_{z})}{A}{0}{(P_{3},P_{2},P_{1})}{(0,0,0)}
  \MOOJointRow{\{E\mathbin{\Vert} C_{3}^{+}\}}{(\frac{-n_{x}-\sqrt{3} n_{y}}{2},\frac{\sqrt{3} n_{x}-n_{y}}{2},n_{z})}{A}{0}{(\frac{-\sqrt{3} P_{2}-P_{3}}{2},\frac{-P_{2}+\sqrt{3} P_{3}}{2},P_{1})}{(0,0,0)}
  \MOOJointRow{\{E\mathbin{\Vert} C_{3}^{-}\}}{(\frac{-n_{x}+\sqrt{3} n_{y}}{2},\frac{-\sqrt{3} n_{x}-n_{y}}{2},n_{z})}{A}{0}{(\frac{\sqrt{3} P_{2}-P_{3}}{2},\frac{-P_{2}-\sqrt{3} P_{3}}{2},P_{1})}{(0,0,0)}
  \MOOJointRow{\{E\mathbin{\Vert} C_{2z}\}}{(-n_{x},-n_{y},n_{z})}{A}{0}{(-P_{3},-P_{2},P_{1})}{(0,0,0)}
  \MOOJointRow{\{E\mathbin{\Vert} C_{6}^{-}\}}{(\frac{n_{x}+\sqrt{3} n_{y}}{2},\frac{-\sqrt{3} n_{x}+n_{y}}{2},n_{z})}{A}{0}{(\frac{\sqrt{3} P_{2}+P_{3}}{2},\frac{P_{2}-\sqrt{3} P_{3}}{2},P_{1})}{(0,0,0)}
  \MOOJointRow{\{E\mathbin{\Vert} C_{6}^{+}\}}{(\frac{n_{x}-\sqrt{3} n_{y}}{2},\frac{\sqrt{3} n_{x}+n_{y}}{2},n_{z})}{A}{0}{(\frac{-\sqrt{3} P_{2}+P_{3}}{2},\frac{P_{2}+\sqrt{3} P_{3}}{2},P_{1})}{(0,0,0)}
  \MOOJointRow{\{E\mathbin{\Vert} C_{23}^{''}\}}{(\frac{n_{x}-\sqrt{3} n_{y}}{2},\frac{-\sqrt{3} n_{x}-n_{y}}{2},-n_{z})}{A}{0}{(\frac{-\sqrt{3} P_{2}+P_{3}}{2},\frac{-P_{2}-\sqrt{3} P_{3}}{2},-P_{1})}{(0,0,0)}
  \MOOJointRow{\{E\mathbin{\Vert} C_{2y}\}}{(-n_{x},n_{y},-n_{z})}{A}{0}{(-P_{3},P_{2},-P_{1})}{(0,0,0)}
  \MOOJointRow{\{E\mathbin{\Vert} C_{22}^{''}\}}{(\frac{n_{x}+\sqrt{3} n_{y}}{2},\frac{\sqrt{3} n_{x}-n_{y}}{2},-n_{z})}{A}{0}{(\frac{\sqrt{3} P_{2}+P_{3}}{2},\frac{-P_{2}+\sqrt{3} P_{3}}{2},-P_{1})}{(0,0,0)}
  \MOOJointRow{\{E\mathbin{\Vert} C_{23}^{'}\}}{(\frac{-n_{x}+\sqrt{3} n_{y}}{2},\frac{\sqrt{3} n_{x}+n_{y}}{2},-n_{z})}{A}{0}{(\frac{\sqrt{3} P_{2}-P_{3}}{2},\frac{P_{2}+\sqrt{3} P_{3}}{2},-P_{1})}{(0,0,0)}
  \MOOJointRow{\{E\mathbin{\Vert} C_{2x}\}}{(n_{x},-n_{y},-n_{z})}{A}{0}{(P_{3},-P_{2},-P_{1})}{(0,0,0)}
  \MOOJointRow{\{E\mathbin{\Vert} C_{22}^{'}\}}{(\frac{-n_{x}-\sqrt{3} n_{y}}{2},\frac{-\sqrt{3} n_{x}+n_{y}}{2},-n_{z})}{A}{0}{(\frac{-\sqrt{3} P_{2}-P_{3}}{2},\frac{P_{2}-\sqrt{3} P_{3}}{2},-P_{1})}{(0,0,0)}
  \MOOJointRow{\{C_{2\perp}\Theta\mathbin{\Vert} E\}}{(-n_{x},-n_{y},-n_{z})}{A}{0}{(P_{3},P_{2},P_{1})}{(0,0,0)}
  \MOOJointRow{\{C_{2\perp}\Theta\mathbin{\Vert} C_{3}^{+}\}}{(\frac{n_{x}+\sqrt{3} n_{y}}{2},\frac{-\sqrt{3} n_{x}+n_{y}}{2},-n_{z})}{A}{0}{(\frac{-\sqrt{3} P_{2}-P_{3}}{2},\frac{-P_{2}+\sqrt{3} P_{3}}{2},P_{1})}{(0,0,0)}
  \MOOJointRow{\{C_{2\perp}\Theta\mathbin{\Vert} C_{3}^{-}\}}{(\frac{n_{x}-\sqrt{3} n_{y}}{2},\frac{\sqrt{3} n_{x}+n_{y}}{2},-n_{z})}{A}{0}{(\frac{\sqrt{3} P_{2}-P_{3}}{2},\frac{-P_{2}-\sqrt{3} P_{3}}{2},P_{1})}{(0,0,0)}
  \MOOJointRow{\{C_{2\perp}\Theta\mathbin{\Vert} C_{2z}\}}{(n_{x},n_{y},-n_{z})}{A}{0}{(-P_{3},-P_{2},P_{1})}{(0,0,0)}
  \MOOJointRow{\{C_{2\perp}\Theta\mathbin{\Vert} C_{6}^{-}\}}{(\frac{-n_{x}-\sqrt{3} n_{y}}{2},\frac{\sqrt{3} n_{x}-n_{y}}{2},-n_{z})}{A}{0}{(\frac{\sqrt{3} P_{2}+P_{3}}{2},\frac{P_{2}-\sqrt{3} P_{3}}{2},P_{1})}{(0,0,0)}
  \MOOJointRow{\{C_{2\perp}\Theta\mathbin{\Vert} C_{6}^{+}\}}{(\frac{-n_{x}+\sqrt{3} n_{y}}{2},\frac{-\sqrt{3} n_{x}-n_{y}}{2},-n_{z})}{A}{0}{(\frac{-\sqrt{3} P_{2}+P_{3}}{2},\frac{P_{2}+\sqrt{3} P_{3}}{2},P_{1})}{(0,0,0)}
  \MOOJointRow{\{C_{2\perp}\Theta\mathbin{\Vert} C_{23}^{''}\}}{(\frac{-n_{x}+\sqrt{3} n_{y}}{2},\frac{\sqrt{3} n_{x}+n_{y}}{2},n_{z})}{A}{0}{(\frac{-\sqrt{3} P_{2}+P_{3}}{2},\frac{-P_{2}-\sqrt{3} P_{3}}{2},-P_{1})}{(0,0,0)}
  \MOOJointRow{\{C_{2\perp}\Theta\mathbin{\Vert} C_{2y}\}}{(n_{x},-n_{y},n_{z})}{A}{0}{(-P_{3},P_{2},-P_{1})}{(0,0,0)}
  \MOOJointRow{\{C_{2\perp}\Theta\mathbin{\Vert} C_{22}^{''}\}}{(\frac{-n_{x}-\sqrt{3} n_{y}}{2},\frac{-\sqrt{3} n_{x}+n_{y}}{2},n_{z})}{A}{0}{(\frac{\sqrt{3} P_{2}+P_{3}}{2},\frac{-P_{2}+\sqrt{3} P_{3}}{2},-P_{1})}{(0,0,0)}
  \MOOJointRow{\{C_{2\perp}\Theta\mathbin{\Vert} C_{23}^{'}\}}{(\frac{n_{x}-\sqrt{3} n_{y}}{2},\frac{-\sqrt{3} n_{x}-n_{y}}{2},n_{z})}{A}{0}{(\frac{\sqrt{3} P_{2}-P_{3}}{2},\frac{P_{2}+\sqrt{3} P_{3}}{2},-P_{1})}{(0,0,0)}
  \MOOJointRow{\{C_{2\perp}\Theta\mathbin{\Vert} C_{2x}\}}{(-n_{x},n_{y},n_{z})}{A}{0}{(P_{3},-P_{2},-P_{1})}{(0,0,0)}
  \MOOJointRow{\{C_{2\perp}\Theta\mathbin{\Vert} C_{22}^{'}\}}{(\frac{n_{x}+\sqrt{3} n_{y}}{2},\frac{\sqrt{3} n_{x}-n_{y}}{2},n_{z})}{A}{0}{(\frac{-\sqrt{3} P_{2}-P_{3}}{2},\frac{P_{2}-\sqrt{3} P_{3}}{2},-P_{1})}{(0,0,0)}
}
\MOOJointEndTable

\MOOJointTable{Wyckoff MOOs and tensorial forms for \mbox{\texttt{183.1.1.1.L}}, \mbox{\texttt{184.1.1.1.L}}, \mbox{\texttt{185.1.1.1.L}}, \mbox{\texttt{186.1.1.1.L}}}{tab:magnetic-orientation-135,tab:moo-responses-135}
\MOOJointClass{2}{a}{\(G_{a}=\bigl\{\)\(\{E\mathbin{\Vert} E\}\),\allowbreak{} \(\{E\mathbin{\Vert} C_{3}^{+}\}\),\allowbreak{} \(\{E\mathbin{\Vert} C_{3}^{-}\}\),\allowbreak{} \(\{E\mathbin{\Vert} C_{2z}\}\),\allowbreak{} \(\{E\mathbin{\Vert} C_{6}^{-}\}\),\allowbreak{} \(\{E\mathbin{\Vert} C_{6}^{+}\}\),\allowbreak{} \(\{C_{2\perp}\Theta\mathbin{\Vert} \sigma_{v3}\}\),\allowbreak{} \(\{C_{2\perp}\Theta\mathbin{\Vert} \sigma_{y}\}\),\allowbreak{} \(\{C_{2\perp}\Theta\mathbin{\Vert} \sigma_{v2}\}\),\allowbreak{} \(\{C_{2\perp}\Theta\mathbin{\Vert} \sigma_{d3}\}\),\allowbreak{} \(\{C_{2\perp}\Theta\mathbin{\Vert} \sigma_{x}\}\),\allowbreak{} \(\{C_{2\perp}\Theta\mathbin{\Vert} \sigma_{d2}\}\)\(\bigr\}\)}{
  \MOOJointRow{\{E\mathbin{\Vert} E\}}{(0,0,1)}{0}{B}{(0,0,P_{1})}{(0,0,M_{1})}
  \MOOJointRow{\{E\mathbin{\Vert} \sigma_{v3}\}}{(0,0,-1)}{0}{-B}{(0,0,P_{1})}{(0,0,-M_{1})}
}
\MOOJointClass{6}{b}{\(G_{b}=\bigl\{\)\(\{E\mathbin{\Vert} E\}\),\allowbreak{} \(\{E\mathbin{\Vert} \sigma_{v3}\}\),\allowbreak{} \(\{C_{2\perp}\Theta\mathbin{\Vert} C_{2z}\}\),\allowbreak{} \(\{C_{2\perp}\Theta\mathbin{\Vert} \sigma_{d3}\}\)\(\bigr\}\)}{
  \MOOJointRow{\{E\mathbin{\Vert} E\}}{(\sqrt{3},-1,0)}{0}{0}{(0,0,P_{1})}{(-\sqrt{3} M_{1},M_{1},0)}
  \MOOJointRow{\{E\mathbin{\Vert} C_{3}^{+}\}}{(0,2,0)}{0}{0}{(0,0,P_{1})}{(0,-2 M_{1},0)}
  \MOOJointRow{\{E\mathbin{\Vert} C_{3}^{-}\}}{(-\sqrt{3},-1,0)}{0}{0}{(0,0,P_{1})}{(\sqrt{3} M_{1},M_{1},0)}
  \MOOJointRow{\{E\mathbin{\Vert} C_{2z}\}}{(-\sqrt{3},1,0)}{0}{0}{(0,0,P_{1})}{(\sqrt{3} M_{1},-M_{1},0)}
  \MOOJointRow{\{E\mathbin{\Vert} C_{6}^{-}\}}{(0,-2,0)}{0}{0}{(0,0,P_{1})}{(0,2 M_{1},0)}
  \MOOJointRow{\{E\mathbin{\Vert} C_{6}^{+}\}}{(\sqrt{3},1,0)}{0}{0}{(0,0,P_{1})}{(-\sqrt{3} M_{1},-M_{1},0)}
}
\MOOJointClass{6}{c}{\(G_{c}=\bigl\{\)\(\{E\mathbin{\Vert} E\}\),\allowbreak{} \(\{E\mathbin{\Vert} \sigma_{d3}\}\),\allowbreak{} \(\{C_{2\perp}\Theta\mathbin{\Vert} C_{2z}\}\),\allowbreak{} \(\{C_{2\perp}\Theta\mathbin{\Vert} \sigma_{v3}\}\)\(\bigr\}\)}{
  \MOOJointRow{\{E\mathbin{\Vert} E\}}{(1,\sqrt{3},0)}{0}{0}{(0,0,P_{1})}{(\frac{M_{1}}{\sqrt{3}},M_{1},0)}
  \MOOJointRow{\{E\mathbin{\Vert} C_{3}^{+}\}}{(-2,0,0)}{0}{0}{(0,0,P_{1})}{(\frac{-2 M_{1}}{\sqrt{3}},0,0)}
  \MOOJointRow{\{E\mathbin{\Vert} C_{3}^{-}\}}{(1,-\sqrt{3},0)}{0}{0}{(0,0,P_{1})}{(\frac{M_{1}}{\sqrt{3}},-M_{1},0)}
  \MOOJointRow{\{E\mathbin{\Vert} C_{2z}\}}{(-1,-\sqrt{3},0)}{0}{0}{(0,0,P_{1})}{(-\frac{M_{1}}{\sqrt{3}},-M_{1},0)}
  \MOOJointRow{\{E\mathbin{\Vert} C_{6}^{-}\}}{(2,0,0)}{0}{0}{(0,0,P_{1})}{(\frac{2 M_{1}}{\sqrt{3}},0,0)}
  \MOOJointRow{\{E\mathbin{\Vert} C_{6}^{+}\}}{(-1,\sqrt{3},0)}{0}{0}{(0,0,P_{1})}{(-\frac{M_{1}}{\sqrt{3}},M_{1},0)}
}
\MOOJointClass{12}{d}{\(G_{d}=\bigl\{\)\(\{E\mathbin{\Vert} E\}\),\allowbreak{} \(\{C_{2\perp}\Theta\mathbin{\Vert} C_{2z}\}\)\(\bigr\}\)}{
  \MOOJointRow{\{E\mathbin{\Vert} E\}}{(n_{x},n_{y},0)}{A}{0}{(0,0,P_{1})}{(M_{2},M_{1},0)}
  \MOOJointRow{\{E\mathbin{\Vert} C_{3}^{+}\}}{(\frac{-n_{x}-\sqrt{3} n_{y}}{2},\frac{\sqrt{3} n_{x}-n_{y}}{2},0)}{A}{0}{(0,0,P_{1})}{(\frac{-\sqrt{3} M_{1}-M_{2}}{2},\frac{-M_{1}+\sqrt{3} M_{2}}{2},0)}
  \MOOJointRow{\{E\mathbin{\Vert} C_{3}^{-}\}}{(\frac{-n_{x}+\sqrt{3} n_{y}}{2},\frac{-\sqrt{3} n_{x}-n_{y}}{2},0)}{A}{0}{(0,0,P_{1})}{(\frac{\sqrt{3} M_{1}-M_{2}}{2},\frac{-M_{1}-\sqrt{3} M_{2}}{2},0)}
  \MOOJointRow{\{E\mathbin{\Vert} C_{2z}\}}{(-n_{x},-n_{y},0)}{A}{0}{(0,0,P_{1})}{(-M_{2},-M_{1},0)}
  \MOOJointRow{\{E\mathbin{\Vert} C_{6}^{-}\}}{(\frac{n_{x}+\sqrt{3} n_{y}}{2},\frac{-\sqrt{3} n_{x}+n_{y}}{2},0)}{A}{0}{(0,0,P_{1})}{(\frac{\sqrt{3} M_{1}+M_{2}}{2},\frac{M_{1}-\sqrt{3} M_{2}}{2},0)}
  \MOOJointRow{\{E\mathbin{\Vert} C_{6}^{+}\}}{(\frac{n_{x}-\sqrt{3} n_{y}}{2},\frac{\sqrt{3} n_{x}+n_{y}}{2},0)}{A}{0}{(0,0,P_{1})}{(\frac{-\sqrt{3} M_{1}+M_{2}}{2},\frac{M_{1}+\sqrt{3} M_{2}}{2},0)}
  \MOOJointRow{\{E\mathbin{\Vert} \sigma_{v3}\}}{(\frac{n_{x}-\sqrt{3} n_{y}}{2},\frac{-\sqrt{3} n_{x}-n_{y}}{2},0)}{-A}{0}{(0,0,P_{1})}{(\frac{-\sqrt{3} M_{1}+M_{2}}{2},\frac{-M_{1}-\sqrt{3} M_{2}}{2},0)}
  \MOOJointRow{\{E\mathbin{\Vert} \sigma_{y}\}}{(-n_{x},n_{y},0)}{-A}{0}{(0,0,P_{1})}{(-M_{2},M_{1},0)}
  \MOOJointRow{\{E\mathbin{\Vert} \sigma_{v2}\}}{(\frac{n_{x}+\sqrt{3} n_{y}}{2},\frac{\sqrt{3} n_{x}-n_{y}}{2},0)}{-A}{0}{(0,0,P_{1})}{(\frac{\sqrt{3} M_{1}+M_{2}}{2},\frac{-M_{1}+\sqrt{3} M_{2}}{2},0)}
  \MOOJointRow{\{E\mathbin{\Vert} \sigma_{d3}\}}{(\frac{-n_{x}+\sqrt{3} n_{y}}{2},\frac{\sqrt{3} n_{x}+n_{y}}{2},0)}{-A}{0}{(0,0,P_{1})}{(\frac{\sqrt{3} M_{1}-M_{2}}{2},\frac{M_{1}+\sqrt{3} M_{2}}{2},0)}
  \MOOJointRow{\{E\mathbin{\Vert} \sigma_{x}\}}{(n_{x},-n_{y},0)}{-A}{0}{(0,0,P_{1})}{(M_{2},-M_{1},0)}
  \MOOJointRow{\{E\mathbin{\Vert} \sigma_{d2}\}}{(\frac{-n_{x}-\sqrt{3} n_{y}}{2},\frac{-\sqrt{3} n_{x}+n_{y}}{2},0)}{-A}{0}{(0,0,P_{1})}{(\frac{-\sqrt{3} M_{1}-M_{2}}{2},\frac{M_{1}-\sqrt{3} M_{2}}{2},0)}
}
\MOOJointClass{12}{e}{\(G_{e}=\bigl\{\)\(\{E\mathbin{\Vert} E\}\),\allowbreak{} \(\{C_{2\perp}\Theta\mathbin{\Vert} \sigma_{v3}\}\)\(\bigr\}\)}{
  \MOOJointRow{\{E\mathbin{\Vert} E\}}{(n_{x},\sqrt{3} n_{x},n_{z})}{0}{B}{(\frac{P_{2}}{\sqrt{3}},P_{2},P_{1})}{(\frac{M_{2}}{\sqrt{3}},M_{2},M_{1})}
  \MOOJointRow{\{E\mathbin{\Vert} C_{3}^{+}\}}{(-2 n_{x},0,n_{z})}{0}{B}{(\frac{-2 P_{2}}{\sqrt{3}},0,P_{1})}{(\frac{-2 M_{2}}{\sqrt{3}},0,M_{1})}
  \MOOJointRow{\{E\mathbin{\Vert} C_{3}^{-}\}}{(n_{x},-\sqrt{3} n_{x},n_{z})}{0}{B}{(\frac{P_{2}}{\sqrt{3}},-P_{2},P_{1})}{(\frac{M_{2}}{\sqrt{3}},-M_{2},M_{1})}
  \MOOJointRow{\{E\mathbin{\Vert} C_{2z}\}}{(-n_{x},-\sqrt{3} n_{x},n_{z})}{0}{B}{(-\frac{P_{2}}{\sqrt{3}},-P_{2},P_{1})}{(-\frac{M_{2}}{\sqrt{3}},-M_{2},M_{1})}
  \MOOJointRow{\{E\mathbin{\Vert} C_{6}^{-}\}}{(2 n_{x},0,n_{z})}{0}{B}{(\frac{2 P_{2}}{\sqrt{3}},0,P_{1})}{(\frac{2 M_{2}}{\sqrt{3}},0,M_{1})}
  \MOOJointRow{\{E\mathbin{\Vert} C_{6}^{+}\}}{(-n_{x},\sqrt{3} n_{x},n_{z})}{0}{B}{(-\frac{P_{2}}{\sqrt{3}},P_{2},P_{1})}{(-\frac{M_{2}}{\sqrt{3}},M_{2},M_{1})}
  \MOOJointRow{\{E\mathbin{\Vert} \sigma_{v3}\}}{(-n_{x},-\sqrt{3} n_{x},-n_{z})}{0}{-B}{(\frac{P_{2}}{\sqrt{3}},P_{2},P_{1})}{(-\frac{M_{2}}{\sqrt{3}},-M_{2},-M_{1})}
  \MOOJointRow{\{E\mathbin{\Vert} \sigma_{y}\}}{(-n_{x},\sqrt{3} n_{x},-n_{z})}{0}{-B}{(\frac{P_{2}}{\sqrt{3}},-P_{2},P_{1})}{(-\frac{M_{2}}{\sqrt{3}},M_{2},-M_{1})}
  \MOOJointRow{\{E\mathbin{\Vert} \sigma_{v2}\}}{(2 n_{x},0,-n_{z})}{0}{-B}{(\frac{-2 P_{2}}{\sqrt{3}},0,P_{1})}{(\frac{2 M_{2}}{\sqrt{3}},0,-M_{1})}
  \MOOJointRow{\{E\mathbin{\Vert} \sigma_{d3}\}}{(n_{x},\sqrt{3} n_{x},-n_{z})}{0}{-B}{(-\frac{P_{2}}{\sqrt{3}},-P_{2},P_{1})}{(\frac{M_{2}}{\sqrt{3}},M_{2},-M_{1})}
  \MOOJointRow{\{E\mathbin{\Vert} \sigma_{x}\}}{(n_{x},-\sqrt{3} n_{x},-n_{z})}{0}{-B}{(-\frac{P_{2}}{\sqrt{3}},P_{2},P_{1})}{(\frac{M_{2}}{\sqrt{3}},-M_{2},-M_{1})}
  \MOOJointRow{\{E\mathbin{\Vert} \sigma_{d2}\}}{(-2 n_{x},0,-n_{z})}{0}{-B}{(\frac{2 P_{2}}{\sqrt{3}},0,P_{1})}{(\frac{-2 M_{2}}{\sqrt{3}},0,-M_{1})}
}
\MOOJointClass{12}{f}{\(G_{f}=\bigl\{\)\(\{E\mathbin{\Vert} E\}\),\allowbreak{} \(\{C_{2\perp}\Theta\mathbin{\Vert} \sigma_{d3}\}\)\(\bigr\}\)}{
  \MOOJointRow{\{E\mathbin{\Vert} E\}}{(\sqrt{3} n_{x},-n_{x},n_{z})}{0}{B}{(-\sqrt{3} P_{2},P_{2},P_{1})}{(-\sqrt{3} M_{2},M_{2},M_{1})}
  \MOOJointRow{\{E\mathbin{\Vert} C_{3}^{+}\}}{(0,2 n_{x},n_{z})}{0}{B}{(0,-2 P_{2},P_{1})}{(0,-2 M_{2},M_{1})}
  \MOOJointRow{\{E\mathbin{\Vert} C_{3}^{-}\}}{(-\sqrt{3} n_{x},-n_{x},n_{z})}{0}{B}{(\sqrt{3} P_{2},P_{2},P_{1})}{(\sqrt{3} M_{2},M_{2},M_{1})}
  \MOOJointRow{\{E\mathbin{\Vert} C_{2z}\}}{(-\sqrt{3} n_{x},n_{x},n_{z})}{0}{B}{(\sqrt{3} P_{2},-P_{2},P_{1})}{(\sqrt{3} M_{2},-M_{2},M_{1})}
  \MOOJointRow{\{E\mathbin{\Vert} C_{6}^{-}\}}{(0,-2 n_{x},n_{z})}{0}{B}{(0,2 P_{2},P_{1})}{(0,2 M_{2},M_{1})}
  \MOOJointRow{\{E\mathbin{\Vert} C_{6}^{+}\}}{(\sqrt{3} n_{x},n_{x},n_{z})}{0}{B}{(-\sqrt{3} P_{2},-P_{2},P_{1})}{(-\sqrt{3} M_{2},-M_{2},M_{1})}
  \MOOJointRow{\{E\mathbin{\Vert} \sigma_{v3}\}}{(\sqrt{3} n_{x},-n_{x},-n_{z})}{0}{-B}{(\sqrt{3} P_{2},-P_{2},P_{1})}{(-\sqrt{3} M_{2},M_{2},-M_{1})}
  \MOOJointRow{\{E\mathbin{\Vert} \sigma_{y}\}}{(-\sqrt{3} n_{x},-n_{x},-n_{z})}{0}{-B}{(-\sqrt{3} P_{2},-P_{2},P_{1})}{(\sqrt{3} M_{2},M_{2},-M_{1})}
  \MOOJointRow{\{E\mathbin{\Vert} \sigma_{v2}\}}{(0,2 n_{x},-n_{z})}{0}{-B}{(0,2 P_{2},P_{1})}{(0,-2 M_{2},-M_{1})}
  \MOOJointRow{\{E\mathbin{\Vert} \sigma_{d3}\}}{(-\sqrt{3} n_{x},n_{x},-n_{z})}{0}{-B}{(-\sqrt{3} P_{2},P_{2},P_{1})}{(\sqrt{3} M_{2},-M_{2},-M_{1})}
  \MOOJointRow{\{E\mathbin{\Vert} \sigma_{x}\}}{(\sqrt{3} n_{x},n_{x},-n_{z})}{0}{-B}{(\sqrt{3} P_{2},P_{2},P_{1})}{(-\sqrt{3} M_{2},-M_{2},-M_{1})}
  \MOOJointRow{\{E\mathbin{\Vert} \sigma_{d2}\}}{(0,-2 n_{x},-n_{z})}{0}{-B}{(0,-2 P_{2},P_{1})}{(0,2 M_{2},-M_{1})}
}
\MOOJointClass{24}{g}{\(G_{g}=\bigl\{\)\(\{E\mathbin{\Vert} E\}\)\(\bigr\}\)}{
  \MOOJointRow{\{E\mathbin{\Vert} E\}}{(n_{x},n_{y},n_{z})}{A}{B}{(P_{3},P_{2},P_{1})}{(M_{3},M_{2},M_{1})}
  \MOOJointRow{\{E\mathbin{\Vert} C_{3}^{+}\}}{(\frac{-n_{x}-\sqrt{3} n_{y}}{2},\frac{\sqrt{3} n_{x}-n_{y}}{2},n_{z})}{A}{B}{(\frac{-\sqrt{3} P_{2}-P_{3}}{2},\frac{-P_{2}+\sqrt{3} P_{3}}{2},P_{1})}{(\frac{-\sqrt{3} M_{2}-M_{3}}{2},\frac{-M_{2}+\sqrt{3} M_{3}}{2},M_{1})}
  \MOOJointRow{\{E\mathbin{\Vert} C_{3}^{-}\}}{(\frac{-n_{x}+\sqrt{3} n_{y}}{2},\frac{-\sqrt{3} n_{x}-n_{y}}{2},n_{z})}{A}{B}{(\frac{\sqrt{3} P_{2}-P_{3}}{2},\frac{-P_{2}-\sqrt{3} P_{3}}{2},P_{1})}{(\frac{\sqrt{3} M_{2}-M_{3}}{2},\frac{-M_{2}-\sqrt{3} M_{3}}{2},M_{1})}
  \MOOJointRow{\{E\mathbin{\Vert} C_{2z}\}}{(-n_{x},-n_{y},n_{z})}{A}{B}{(-P_{3},-P_{2},P_{1})}{(-M_{3},-M_{2},M_{1})}
  \MOOJointRow{\{E\mathbin{\Vert} C_{6}^{-}\}}{(\frac{n_{x}+\sqrt{3} n_{y}}{2},\frac{-\sqrt{3} n_{x}+n_{y}}{2},n_{z})}{A}{B}{(\frac{\sqrt{3} P_{2}+P_{3}}{2},\frac{P_{2}-\sqrt{3} P_{3}}{2},P_{1})}{(\frac{\sqrt{3} M_{2}+M_{3}}{2},\frac{M_{2}-\sqrt{3} M_{3}}{2},M_{1})}
  \MOOJointRow{\{E\mathbin{\Vert} C_{6}^{+}\}}{(\frac{n_{x}-\sqrt{3} n_{y}}{2},\frac{\sqrt{3} n_{x}+n_{y}}{2},n_{z})}{A}{B}{(\frac{-\sqrt{3} P_{2}+P_{3}}{2},\frac{P_{2}+\sqrt{3} P_{3}}{2},P_{1})}{(\frac{-\sqrt{3} M_{2}+M_{3}}{2},\frac{M_{2}+\sqrt{3} M_{3}}{2},M_{1})}
  \MOOJointRow{\{E\mathbin{\Vert} \sigma_{v3}\}}{(\frac{n_{x}-\sqrt{3} n_{y}}{2},\frac{-\sqrt{3} n_{x}-n_{y}}{2},-n_{z})}{-A}{-B}{(\frac{\sqrt{3} P_{2}-P_{3}}{2},\frac{P_{2}+\sqrt{3} P_{3}}{2},P_{1})}{(\frac{-\sqrt{3} M_{2}+M_{3}}{2},\frac{-M_{2}-\sqrt{3} M_{3}}{2},-M_{1})}
  \MOOJointRow{\{E\mathbin{\Vert} \sigma_{y}\}}{(-n_{x},n_{y},-n_{z})}{-A}{-B}{(P_{3},-P_{2},P_{1})}{(-M_{3},M_{2},-M_{1})}
  \MOOJointRow{\{E\mathbin{\Vert} \sigma_{v2}\}}{(\frac{n_{x}+\sqrt{3} n_{y}}{2},\frac{\sqrt{3} n_{x}-n_{y}}{2},-n_{z})}{-A}{-B}{(\frac{-\sqrt{3} P_{2}-P_{3}}{2},\frac{P_{2}-\sqrt{3} P_{3}}{2},P_{1})}{(\frac{\sqrt{3} M_{2}+M_{3}}{2},\frac{-M_{2}+\sqrt{3} M_{3}}{2},-M_{1})}
  \MOOJointRow{\{E\mathbin{\Vert} \sigma_{d3}\}}{(\frac{-n_{x}+\sqrt{3} n_{y}}{2},\frac{\sqrt{3} n_{x}+n_{y}}{2},-n_{z})}{-A}{-B}{(\frac{-\sqrt{3} P_{2}+P_{3}}{2},\frac{-P_{2}-\sqrt{3} P_{3}}{2},P_{1})}{(\frac{\sqrt{3} M_{2}-M_{3}}{2},\frac{M_{2}+\sqrt{3} M_{3}}{2},-M_{1})}
  \MOOJointRow{\{E\mathbin{\Vert} \sigma_{x}\}}{(n_{x},-n_{y},-n_{z})}{-A}{-B}{(-P_{3},P_{2},P_{1})}{(M_{3},-M_{2},-M_{1})}
  \MOOJointRow{\{E\mathbin{\Vert} \sigma_{d2}\}}{(\frac{-n_{x}-\sqrt{3} n_{y}}{2},\frac{-\sqrt{3} n_{x}+n_{y}}{2},-n_{z})}{-A}{-B}{(\frac{\sqrt{3} P_{2}+P_{3}}{2},\frac{-P_{2}+\sqrt{3} P_{3}}{2},P_{1})}{(\frac{-\sqrt{3} M_{2}-M_{3}}{2},\frac{M_{2}-\sqrt{3} M_{3}}{2},-M_{1})}
  \MOOJointRow{\{C_{2\perp}\Theta\mathbin{\Vert} E\}}{(-n_{x},-n_{y},-n_{z})}{A}{-B}{(P_{3},P_{2},P_{1})}{(-M_{3},-M_{2},-M_{1})}
  \MOOJointRow{\{C_{2\perp}\Theta\mathbin{\Vert} C_{3}^{+}\}}{(\frac{n_{x}+\sqrt{3} n_{y}}{2},\frac{-\sqrt{3} n_{x}+n_{y}}{2},-n_{z})}{A}{-B}{(\frac{-\sqrt{3} P_{2}-P_{3}}{2},\frac{-P_{2}+\sqrt{3} P_{3}}{2},P_{1})}{(\frac{\sqrt{3} M_{2}+M_{3}}{2},\frac{M_{2}-\sqrt{3} M_{3}}{2},-M_{1})}
  \MOOJointRow{\{C_{2\perp}\Theta\mathbin{\Vert} C_{3}^{-}\}}{(\frac{n_{x}-\sqrt{3} n_{y}}{2},\frac{\sqrt{3} n_{x}+n_{y}}{2},-n_{z})}{A}{-B}{(\frac{\sqrt{3} P_{2}-P_{3}}{2},\frac{-P_{2}-\sqrt{3} P_{3}}{2},P_{1})}{(\frac{-\sqrt{3} M_{2}+M_{3}}{2},\frac{M_{2}+\sqrt{3} M_{3}}{2},-M_{1})}
  \MOOJointRow{\{C_{2\perp}\Theta\mathbin{\Vert} C_{2z}\}}{(n_{x},n_{y},-n_{z})}{A}{-B}{(-P_{3},-P_{2},P_{1})}{(M_{3},M_{2},-M_{1})}
  \MOOJointRow{\{C_{2\perp}\Theta\mathbin{\Vert} C_{6}^{-}\}}{(\frac{-n_{x}-\sqrt{3} n_{y}}{2},\frac{\sqrt{3} n_{x}-n_{y}}{2},-n_{z})}{A}{-B}{(\frac{\sqrt{3} P_{2}+P_{3}}{2},\frac{P_{2}-\sqrt{3} P_{3}}{2},P_{1})}{(\frac{-\sqrt{3} M_{2}-M_{3}}{2},\frac{-M_{2}+\sqrt{3} M_{3}}{2},-M_{1})}
  \MOOJointRow{\{C_{2\perp}\Theta\mathbin{\Vert} C_{6}^{+}\}}{(\frac{-n_{x}+\sqrt{3} n_{y}}{2},\frac{-\sqrt{3} n_{x}-n_{y}}{2},-n_{z})}{A}{-B}{(\frac{-\sqrt{3} P_{2}+P_{3}}{2},\frac{P_{2}+\sqrt{3} P_{3}}{2},P_{1})}{(\frac{\sqrt{3} M_{2}-M_{3}}{2},\frac{-M_{2}-\sqrt{3} M_{3}}{2},-M_{1})}
  \MOOJointRow{\{C_{2\perp}\Theta\mathbin{\Vert} \sigma_{v3}\}}{(\frac{-n_{x}+\sqrt{3} n_{y}}{2},\frac{\sqrt{3} n_{x}+n_{y}}{2},n_{z})}{-A}{B}{(\frac{\sqrt{3} P_{2}-P_{3}}{2},\frac{P_{2}+\sqrt{3} P_{3}}{2},P_{1})}{(\frac{\sqrt{3} M_{2}-M_{3}}{2},\frac{M_{2}+\sqrt{3} M_{3}}{2},M_{1})}
  \MOOJointRow{\{C_{2\perp}\Theta\mathbin{\Vert} \sigma_{y}\}}{(n_{x},-n_{y},n_{z})}{-A}{B}{(P_{3},-P_{2},P_{1})}{(M_{3},-M_{2},M_{1})}
  \MOOJointRow{\{C_{2\perp}\Theta\mathbin{\Vert} \sigma_{v2}\}}{(\frac{-n_{x}-\sqrt{3} n_{y}}{2},\frac{-\sqrt{3} n_{x}+n_{y}}{2},n_{z})}{-A}{B}{(\frac{-\sqrt{3} P_{2}-P_{3}}{2},\frac{P_{2}-\sqrt{3} P_{3}}{2},P_{1})}{(\frac{-\sqrt{3} M_{2}-M_{3}}{2},\frac{M_{2}-\sqrt{3} M_{3}}{2},M_{1})}
  \MOOJointRow{\{C_{2\perp}\Theta\mathbin{\Vert} \sigma_{d3}\}}{(\frac{n_{x}-\sqrt{3} n_{y}}{2},\frac{-\sqrt{3} n_{x}-n_{y}}{2},n_{z})}{-A}{B}{(\frac{-\sqrt{3} P_{2}+P_{3}}{2},\frac{-P_{2}-\sqrt{3} P_{3}}{2},P_{1})}{(\frac{-\sqrt{3} M_{2}+M_{3}}{2},\frac{-M_{2}-\sqrt{3} M_{3}}{2},M_{1})}
  \MOOJointRow{\{C_{2\perp}\Theta\mathbin{\Vert} \sigma_{x}\}}{(-n_{x},n_{y},n_{z})}{-A}{B}{(-P_{3},P_{2},P_{1})}{(-M_{3},M_{2},M_{1})}
  \MOOJointRow{\{C_{2\perp}\Theta\mathbin{\Vert} \sigma_{d2}\}}{(\frac{n_{x}+\sqrt{3} n_{y}}{2},\frac{\sqrt{3} n_{x}-n_{y}}{2},n_{z})}{-A}{B}{(\frac{\sqrt{3} P_{2}+P_{3}}{2},\frac{-P_{2}+\sqrt{3} P_{3}}{2},P_{1})}{(\frac{\sqrt{3} M_{2}+M_{3}}{2},\frac{-M_{2}+\sqrt{3} M_{3}}{2},M_{1})}
}
\MOOJointEndTable

\MOOJointTable{Wyckoff MOOs and tensorial forms for \mbox{\texttt{183.1.2.1.L}}, \mbox{\texttt{184.1.2.1.L}}, \mbox{\texttt{185.1.2.1.L}}, \mbox{\texttt{186.1.2.1.L}}}{tab:magnetic-orientation-136,tab:moo-responses-136}
\MOOJointClass{2}{a}{\(G_{a}=\bigl\{\)\(\{E\mathbin{\Vert} E\}\),\allowbreak{} \(\{E\mathbin{\Vert} C_{3}^{+}\}\),\allowbreak{} \(\{E\mathbin{\Vert} C_{3}^{-}\}\),\allowbreak{} \(\{E\mathbin{\Vert} C_{2z}\}\),\allowbreak{} \(\{E\mathbin{\Vert} C_{6}^{-}\}\),\allowbreak{} \(\{E\mathbin{\Vert} C_{6}^{+}\}\),\allowbreak{} \(\{C_{2\perp}\mathbin{\Vert} \sigma_{v3}\}\),\allowbreak{} \(\{C_{2\perp}\mathbin{\Vert} \sigma_{y}\}\),\allowbreak{} \(\{C_{2\perp}\mathbin{\Vert} \sigma_{v2}\}\),\allowbreak{} \(\{C_{2\perp}\mathbin{\Vert} \sigma_{d3}\}\),\allowbreak{} \(\{C_{2\perp}\mathbin{\Vert} \sigma_{x}\}\),\allowbreak{} \(\{C_{2\perp}\mathbin{\Vert} \sigma_{d2}\}\)\(\bigr\}\)}{
  \MOOJointRow{\{E\mathbin{\Vert} E\}}{(0,0,1)}{0}{0}{(0,0,P_{1})}{(0,0,0)}
  \MOOJointRow{\{\Theta\mathbin{\Vert} \sigma_{v3}\}}{(0,0,-1)}{0}{0}{(0,0,P_{1})}{(0,0,0)}
}
\MOOJointClass{6}{b}{\(G_{b}=\bigl\{\)\(\{E\mathbin{\Vert} E\}\),\allowbreak{} \(\{\Theta\mathbin{\Vert} \sigma_{v3}\}\),\allowbreak{} \(\{C_{2\perp}\Theta\mathbin{\Vert} C_{2z}\}\),\allowbreak{} \(\{C_{2\perp}\mathbin{\Vert} \sigma_{d3}\}\)\(\bigr\}\)}{
  \MOOJointRow{\{E\mathbin{\Vert} E\}}{(\sqrt{3},-1,0)}{0}{0}{(0,0,P_{1})}{(\frac{M_{1}}{\sqrt{3}},M_{1},0)}
  \MOOJointRow{\{E\mathbin{\Vert} C_{3}^{+}\}}{(0,2,0)}{0}{0}{(0,0,P_{1})}{(\frac{-2 M_{1}}{\sqrt{3}},0,0)}
  \MOOJointRow{\{E\mathbin{\Vert} C_{3}^{-}\}}{(-\sqrt{3},-1,0)}{0}{0}{(0,0,P_{1})}{(\frac{M_{1}}{\sqrt{3}},-M_{1},0)}
  \MOOJointRow{\{E\mathbin{\Vert} C_{2z}\}}{(-\sqrt{3},1,0)}{0}{0}{(0,0,P_{1})}{(-\frac{M_{1}}{\sqrt{3}},-M_{1},0)}
  \MOOJointRow{\{E\mathbin{\Vert} C_{6}^{-}\}}{(0,-2,0)}{0}{0}{(0,0,P_{1})}{(\frac{2 M_{1}}{\sqrt{3}},0,0)}
  \MOOJointRow{\{E\mathbin{\Vert} C_{6}^{+}\}}{(\sqrt{3},1,0)}{0}{0}{(0,0,P_{1})}{(-\frac{M_{1}}{\sqrt{3}},M_{1},0)}
}
\MOOJointClass{6}{c}{\(G_{c}=\bigl\{\)\(\{E\mathbin{\Vert} E\}\),\allowbreak{} \(\{\Theta\mathbin{\Vert} \sigma_{d3}\}\),\allowbreak{} \(\{C_{2\perp}\Theta\mathbin{\Vert} C_{2z}\}\),\allowbreak{} \(\{C_{2\perp}\mathbin{\Vert} \sigma_{v3}\}\)\(\bigr\}\)}{
  \MOOJointRow{\{E\mathbin{\Vert} E\}}{(1,\sqrt{3},0)}{0}{0}{(0,0,P_{1})}{(-\sqrt{3} M_{1},M_{1},0)}
  \MOOJointRow{\{E\mathbin{\Vert} C_{3}^{+}\}}{(-2,0,0)}{0}{0}{(0,0,P_{1})}{(0,-2 M_{1},0)}
  \MOOJointRow{\{E\mathbin{\Vert} C_{3}^{-}\}}{(1,-\sqrt{3},0)}{0}{0}{(0,0,P_{1})}{(\sqrt{3} M_{1},M_{1},0)}
  \MOOJointRow{\{E\mathbin{\Vert} C_{2z}\}}{(-1,-\sqrt{3},0)}{0}{0}{(0,0,P_{1})}{(\sqrt{3} M_{1},-M_{1},0)}
  \MOOJointRow{\{E\mathbin{\Vert} C_{6}^{-}\}}{(2,0,0)}{0}{0}{(0,0,P_{1})}{(0,2 M_{1},0)}
  \MOOJointRow{\{E\mathbin{\Vert} C_{6}^{+}\}}{(-1,\sqrt{3},0)}{0}{0}{(0,0,P_{1})}{(-\sqrt{3} M_{1},-M_{1},0)}
}
\MOOJointClass{12}{d}{\(G_{d}=\bigl\{\)\(\{E\mathbin{\Vert} E\}\),\allowbreak{} \(\{C_{2\perp}\Theta\mathbin{\Vert} C_{2z}\}\)\(\bigr\}\)}{
  \MOOJointRow{\{E\mathbin{\Vert} E\}}{(n_{x},n_{y},0)}{A}{0}{(0,0,P_{1})}{(M_{2},M_{1},0)}
  \MOOJointRow{\{E\mathbin{\Vert} C_{3}^{+}\}}{(\frac{-n_{x}-\sqrt{3} n_{y}}{2},\frac{\sqrt{3} n_{x}-n_{y}}{2},0)}{A}{0}{(0,0,P_{1})}{(\frac{-\sqrt{3} M_{1}-M_{2}}{2},\frac{-M_{1}+\sqrt{3} M_{2}}{2},0)}
  \MOOJointRow{\{E\mathbin{\Vert} C_{3}^{-}\}}{(\frac{-n_{x}+\sqrt{3} n_{y}}{2},\frac{-\sqrt{3} n_{x}-n_{y}}{2},0)}{A}{0}{(0,0,P_{1})}{(\frac{\sqrt{3} M_{1}-M_{2}}{2},\frac{-M_{1}-\sqrt{3} M_{2}}{2},0)}
  \MOOJointRow{\{E\mathbin{\Vert} C_{2z}\}}{(-n_{x},-n_{y},0)}{A}{0}{(0,0,P_{1})}{(-M_{2},-M_{1},0)}
  \MOOJointRow{\{E\mathbin{\Vert} C_{6}^{-}\}}{(\frac{n_{x}+\sqrt{3} n_{y}}{2},\frac{-\sqrt{3} n_{x}+n_{y}}{2},0)}{A}{0}{(0,0,P_{1})}{(\frac{\sqrt{3} M_{1}+M_{2}}{2},\frac{M_{1}-\sqrt{3} M_{2}}{2},0)}
  \MOOJointRow{\{E\mathbin{\Vert} C_{6}^{+}\}}{(\frac{n_{x}-\sqrt{3} n_{y}}{2},\frac{\sqrt{3} n_{x}+n_{y}}{2},0)}{A}{0}{(0,0,P_{1})}{(\frac{-\sqrt{3} M_{1}+M_{2}}{2},\frac{M_{1}+\sqrt{3} M_{2}}{2},0)}
  \MOOJointRow{\{\Theta\mathbin{\Vert} \sigma_{v3}\}}{(\frac{n_{x}-\sqrt{3} n_{y}}{2},\frac{-\sqrt{3} n_{x}-n_{y}}{2},0)}{-A}{0}{(0,0,P_{1})}{(\frac{\sqrt{3} M_{1}-M_{2}}{2},\frac{M_{1}+\sqrt{3} M_{2}}{2},0)}
  \MOOJointRow{\{\Theta\mathbin{\Vert} \sigma_{y}\}}{(-n_{x},n_{y},0)}{-A}{0}{(0,0,P_{1})}{(M_{2},-M_{1},0)}
  \MOOJointRow{\{\Theta\mathbin{\Vert} \sigma_{v2}\}}{(\frac{n_{x}+\sqrt{3} n_{y}}{2},\frac{\sqrt{3} n_{x}-n_{y}}{2},0)}{-A}{0}{(0,0,P_{1})}{(\frac{-\sqrt{3} M_{1}-M_{2}}{2},\frac{M_{1}-\sqrt{3} M_{2}}{2},0)}
  \MOOJointRow{\{\Theta\mathbin{\Vert} \sigma_{d3}\}}{(\frac{-n_{x}+\sqrt{3} n_{y}}{2},\frac{\sqrt{3} n_{x}+n_{y}}{2},0)}{-A}{0}{(0,0,P_{1})}{(\frac{-\sqrt{3} M_{1}+M_{2}}{2},\frac{-M_{1}-\sqrt{3} M_{2}}{2},0)}
  \MOOJointRow{\{\Theta\mathbin{\Vert} \sigma_{x}\}}{(n_{x},-n_{y},0)}{-A}{0}{(0,0,P_{1})}{(-M_{2},M_{1},0)}
  \MOOJointRow{\{\Theta\mathbin{\Vert} \sigma_{d2}\}}{(\frac{-n_{x}-\sqrt{3} n_{y}}{2},\frac{-\sqrt{3} n_{x}+n_{y}}{2},0)}{-A}{0}{(0,0,P_{1})}{(\frac{\sqrt{3} M_{1}+M_{2}}{2},\frac{-M_{1}+\sqrt{3} M_{2}}{2},0)}
}
\MOOJointClass{12}{e}{\(G_{e}=\bigl\{\)\(\{E\mathbin{\Vert} E\}\),\allowbreak{} \(\{C_{2\perp}\mathbin{\Vert} \sigma_{v3}\}\)\(\bigr\}\)}{
  \MOOJointRow{\{E\mathbin{\Vert} E\}}{(n_{x},\sqrt{3} n_{x},n_{z})}{0}{0}{(\frac{P_{2}}{\sqrt{3}},P_{2},P_{1})}{(-\sqrt{3} M_{1},M_{1},0)}
  \MOOJointRow{\{E\mathbin{\Vert} C_{3}^{+}\}}{(-2 n_{x},0,n_{z})}{0}{0}{(\frac{-2 P_{2}}{\sqrt{3}},0,P_{1})}{(0,-2 M_{1},0)}
  \MOOJointRow{\{E\mathbin{\Vert} C_{3}^{-}\}}{(n_{x},-\sqrt{3} n_{x},n_{z})}{0}{0}{(\frac{P_{2}}{\sqrt{3}},-P_{2},P_{1})}{(\sqrt{3} M_{1},M_{1},0)}
  \MOOJointRow{\{E\mathbin{\Vert} C_{2z}\}}{(-n_{x},-\sqrt{3} n_{x},n_{z})}{0}{0}{(-\frac{P_{2}}{\sqrt{3}},-P_{2},P_{1})}{(\sqrt{3} M_{1},-M_{1},0)}
  \MOOJointRow{\{E\mathbin{\Vert} C_{6}^{-}\}}{(2 n_{x},0,n_{z})}{0}{0}{(\frac{2 P_{2}}{\sqrt{3}},0,P_{1})}{(0,2 M_{1},0)}
  \MOOJointRow{\{E\mathbin{\Vert} C_{6}^{+}\}}{(-n_{x},\sqrt{3} n_{x},n_{z})}{0}{0}{(-\frac{P_{2}}{\sqrt{3}},P_{2},P_{1})}{(-\sqrt{3} M_{1},-M_{1},0)}
  \MOOJointRow{\{\Theta\mathbin{\Vert} \sigma_{v3}\}}{(-n_{x},-\sqrt{3} n_{x},-n_{z})}{0}{0}{(\frac{P_{2}}{\sqrt{3}},P_{2},P_{1})}{(\sqrt{3} M_{1},-M_{1},0)}
  \MOOJointRow{\{\Theta\mathbin{\Vert} \sigma_{y}\}}{(-n_{x},\sqrt{3} n_{x},-n_{z})}{0}{0}{(\frac{P_{2}}{\sqrt{3}},-P_{2},P_{1})}{(-\sqrt{3} M_{1},-M_{1},0)}
  \MOOJointRow{\{\Theta\mathbin{\Vert} \sigma_{v2}\}}{(2 n_{x},0,-n_{z})}{0}{0}{(\frac{-2 P_{2}}{\sqrt{3}},0,P_{1})}{(0,2 M_{1},0)}
  \MOOJointRow{\{\Theta\mathbin{\Vert} \sigma_{d3}\}}{(n_{x},\sqrt{3} n_{x},-n_{z})}{0}{0}{(-\frac{P_{2}}{\sqrt{3}},-P_{2},P_{1})}{(-\sqrt{3} M_{1},M_{1},0)}
  \MOOJointRow{\{\Theta\mathbin{\Vert} \sigma_{x}\}}{(n_{x},-\sqrt{3} n_{x},-n_{z})}{0}{0}{(-\frac{P_{2}}{\sqrt{3}},P_{2},P_{1})}{(\sqrt{3} M_{1},M_{1},0)}
  \MOOJointRow{\{\Theta\mathbin{\Vert} \sigma_{d2}\}}{(-2 n_{x},0,-n_{z})}{0}{0}{(\frac{2 P_{2}}{\sqrt{3}},0,P_{1})}{(0,-2 M_{1},0)}
}
\MOOJointClass{12}{f}{\(G_{f}=\bigl\{\)\(\{E\mathbin{\Vert} E\}\),\allowbreak{} \(\{C_{2\perp}\mathbin{\Vert} \sigma_{d3}\}\)\(\bigr\}\)}{
  \MOOJointRow{\{E\mathbin{\Vert} E\}}{(\sqrt{3} n_{x},-n_{x},n_{z})}{0}{0}{(-\sqrt{3} P_{2},P_{2},P_{1})}{(\frac{M_{1}}{\sqrt{3}},M_{1},0)}
  \MOOJointRow{\{E\mathbin{\Vert} C_{3}^{+}\}}{(0,2 n_{x},n_{z})}{0}{0}{(0,-2 P_{2},P_{1})}{(\frac{-2 M_{1}}{\sqrt{3}},0,0)}
  \MOOJointRow{\{E\mathbin{\Vert} C_{3}^{-}\}}{(-\sqrt{3} n_{x},-n_{x},n_{z})}{0}{0}{(\sqrt{3} P_{2},P_{2},P_{1})}{(\frac{M_{1}}{\sqrt{3}},-M_{1},0)}
  \MOOJointRow{\{E\mathbin{\Vert} C_{2z}\}}{(-\sqrt{3} n_{x},n_{x},n_{z})}{0}{0}{(\sqrt{3} P_{2},-P_{2},P_{1})}{(-\frac{M_{1}}{\sqrt{3}},-M_{1},0)}
  \MOOJointRow{\{E\mathbin{\Vert} C_{6}^{-}\}}{(0,-2 n_{x},n_{z})}{0}{0}{(0,2 P_{2},P_{1})}{(\frac{2 M_{1}}{\sqrt{3}},0,0)}
  \MOOJointRow{\{E\mathbin{\Vert} C_{6}^{+}\}}{(\sqrt{3} n_{x},n_{x},n_{z})}{0}{0}{(-\sqrt{3} P_{2},-P_{2},P_{1})}{(-\frac{M_{1}}{\sqrt{3}},M_{1},0)}
  \MOOJointRow{\{\Theta\mathbin{\Vert} \sigma_{v3}\}}{(\sqrt{3} n_{x},-n_{x},-n_{z})}{0}{0}{(\sqrt{3} P_{2},-P_{2},P_{1})}{(\frac{M_{1}}{\sqrt{3}},M_{1},0)}
  \MOOJointRow{\{\Theta\mathbin{\Vert} \sigma_{y}\}}{(-\sqrt{3} n_{x},-n_{x},-n_{z})}{0}{0}{(-\sqrt{3} P_{2},-P_{2},P_{1})}{(\frac{M_{1}}{\sqrt{3}},-M_{1},0)}
  \MOOJointRow{\{\Theta\mathbin{\Vert} \sigma_{v2}\}}{(0,2 n_{x},-n_{z})}{0}{0}{(0,2 P_{2},P_{1})}{(\frac{-2 M_{1}}{\sqrt{3}},0,0)}
  \MOOJointRow{\{\Theta\mathbin{\Vert} \sigma_{d3}\}}{(-\sqrt{3} n_{x},n_{x},-n_{z})}{0}{0}{(-\sqrt{3} P_{2},P_{2},P_{1})}{(-\frac{M_{1}}{\sqrt{3}},-M_{1},0)}
  \MOOJointRow{\{\Theta\mathbin{\Vert} \sigma_{x}\}}{(\sqrt{3} n_{x},n_{x},-n_{z})}{0}{0}{(\sqrt{3} P_{2},P_{2},P_{1})}{(-\frac{M_{1}}{\sqrt{3}},M_{1},0)}
  \MOOJointRow{\{\Theta\mathbin{\Vert} \sigma_{d2}\}}{(0,-2 n_{x},-n_{z})}{0}{0}{(0,-2 P_{2},P_{1})}{(\frac{2 M_{1}}{\sqrt{3}},0,0)}
}
\MOOJointClass{24}{g}{\(G_{g}=\bigl\{\)\(\{E\mathbin{\Vert} E\}\)\(\bigr\}\)}{
  \MOOJointRow{\{E\mathbin{\Vert} E\}}{(n_{x},n_{y},n_{z})}{A}{B}{(P_{3},P_{2},P_{1})}{(M_{3},M_{2},M_{1})}
  \MOOJointRow{\{E\mathbin{\Vert} C_{3}^{+}\}}{(\frac{-n_{x}-\sqrt{3} n_{y}}{2},\frac{\sqrt{3} n_{x}-n_{y}}{2},n_{z})}{A}{B}{(\frac{-\sqrt{3} P_{2}-P_{3}}{2},\frac{-P_{2}+\sqrt{3} P_{3}}{2},P_{1})}{(\frac{-\sqrt{3} M_{2}-M_{3}}{2},\frac{-M_{2}+\sqrt{3} M_{3}}{2},M_{1})}
  \MOOJointRow{\{E\mathbin{\Vert} C_{3}^{-}\}}{(\frac{-n_{x}+\sqrt{3} n_{y}}{2},\frac{-\sqrt{3} n_{x}-n_{y}}{2},n_{z})}{A}{B}{(\frac{\sqrt{3} P_{2}-P_{3}}{2},\frac{-P_{2}-\sqrt{3} P_{3}}{2},P_{1})}{(\frac{\sqrt{3} M_{2}-M_{3}}{2},\frac{-M_{2}-\sqrt{3} M_{3}}{2},M_{1})}
  \MOOJointRow{\{E\mathbin{\Vert} C_{2z}\}}{(-n_{x},-n_{y},n_{z})}{A}{B}{(-P_{3},-P_{2},P_{1})}{(-M_{3},-M_{2},M_{1})}
  \MOOJointRow{\{E\mathbin{\Vert} C_{6}^{-}\}}{(\frac{n_{x}+\sqrt{3} n_{y}}{2},\frac{-\sqrt{3} n_{x}+n_{y}}{2},n_{z})}{A}{B}{(\frac{\sqrt{3} P_{2}+P_{3}}{2},\frac{P_{2}-\sqrt{3} P_{3}}{2},P_{1})}{(\frac{\sqrt{3} M_{2}+M_{3}}{2},\frac{M_{2}-\sqrt{3} M_{3}}{2},M_{1})}
  \MOOJointRow{\{E\mathbin{\Vert} C_{6}^{+}\}}{(\frac{n_{x}-\sqrt{3} n_{y}}{2},\frac{\sqrt{3} n_{x}+n_{y}}{2},n_{z})}{A}{B}{(\frac{-\sqrt{3} P_{2}+P_{3}}{2},\frac{P_{2}+\sqrt{3} P_{3}}{2},P_{1})}{(\frac{-\sqrt{3} M_{2}+M_{3}}{2},\frac{M_{2}+\sqrt{3} M_{3}}{2},M_{1})}
  \MOOJointRow{\{\Theta\mathbin{\Vert} \sigma_{v3}\}}{(\frac{n_{x}-\sqrt{3} n_{y}}{2},\frac{-\sqrt{3} n_{x}-n_{y}}{2},-n_{z})}{-A}{B}{(\frac{\sqrt{3} P_{2}-P_{3}}{2},\frac{P_{2}+\sqrt{3} P_{3}}{2},P_{1})}{(\frac{\sqrt{3} M_{2}-M_{3}}{2},\frac{M_{2}+\sqrt{3} M_{3}}{2},M_{1})}
  \MOOJointRow{\{\Theta\mathbin{\Vert} \sigma_{y}\}}{(-n_{x},n_{y},-n_{z})}{-A}{B}{(P_{3},-P_{2},P_{1})}{(M_{3},-M_{2},M_{1})}
  \MOOJointRow{\{\Theta\mathbin{\Vert} \sigma_{v2}\}}{(\frac{n_{x}+\sqrt{3} n_{y}}{2},\frac{\sqrt{3} n_{x}-n_{y}}{2},-n_{z})}{-A}{B}{(\frac{-\sqrt{3} P_{2}-P_{3}}{2},\frac{P_{2}-\sqrt{3} P_{3}}{2},P_{1})}{(\frac{-\sqrt{3} M_{2}-M_{3}}{2},\frac{M_{2}-\sqrt{3} M_{3}}{2},M_{1})}
  \MOOJointRow{\{\Theta\mathbin{\Vert} \sigma_{d3}\}}{(\frac{-n_{x}+\sqrt{3} n_{y}}{2},\frac{\sqrt{3} n_{x}+n_{y}}{2},-n_{z})}{-A}{B}{(\frac{-\sqrt{3} P_{2}+P_{3}}{2},\frac{-P_{2}-\sqrt{3} P_{3}}{2},P_{1})}{(\frac{-\sqrt{3} M_{2}+M_{3}}{2},\frac{-M_{2}-\sqrt{3} M_{3}}{2},M_{1})}
  \MOOJointRow{\{\Theta\mathbin{\Vert} \sigma_{x}\}}{(n_{x},-n_{y},-n_{z})}{-A}{B}{(-P_{3},P_{2},P_{1})}{(-M_{3},M_{2},M_{1})}
  \MOOJointRow{\{\Theta\mathbin{\Vert} \sigma_{d2}\}}{(\frac{-n_{x}-\sqrt{3} n_{y}}{2},\frac{-\sqrt{3} n_{x}+n_{y}}{2},-n_{z})}{-A}{B}{(\frac{\sqrt{3} P_{2}+P_{3}}{2},\frac{-P_{2}+\sqrt{3} P_{3}}{2},P_{1})}{(\frac{\sqrt{3} M_{2}+M_{3}}{2},\frac{-M_{2}+\sqrt{3} M_{3}}{2},M_{1})}
  \MOOJointRow{\{C_{2\perp}\Theta\mathbin{\Vert} E\}}{(-n_{x},-n_{y},-n_{z})}{A}{-B}{(P_{3},P_{2},P_{1})}{(-M_{3},-M_{2},-M_{1})}
  \MOOJointRow{\{C_{2\perp}\Theta\mathbin{\Vert} C_{3}^{+}\}}{(\frac{n_{x}+\sqrt{3} n_{y}}{2},\frac{-\sqrt{3} n_{x}+n_{y}}{2},-n_{z})}{A}{-B}{(\frac{-\sqrt{3} P_{2}-P_{3}}{2},\frac{-P_{2}+\sqrt{3} P_{3}}{2},P_{1})}{(\frac{\sqrt{3} M_{2}+M_{3}}{2},\frac{M_{2}-\sqrt{3} M_{3}}{2},-M_{1})}
  \MOOJointRow{\{C_{2\perp}\Theta\mathbin{\Vert} C_{3}^{-}\}}{(\frac{n_{x}-\sqrt{3} n_{y}}{2},\frac{\sqrt{3} n_{x}+n_{y}}{2},-n_{z})}{A}{-B}{(\frac{\sqrt{3} P_{2}-P_{3}}{2},\frac{-P_{2}-\sqrt{3} P_{3}}{2},P_{1})}{(\frac{-\sqrt{3} M_{2}+M_{3}}{2},\frac{M_{2}+\sqrt{3} M_{3}}{2},-M_{1})}
  \MOOJointRow{\{C_{2\perp}\Theta\mathbin{\Vert} C_{2z}\}}{(n_{x},n_{y},-n_{z})}{A}{-B}{(-P_{3},-P_{2},P_{1})}{(M_{3},M_{2},-M_{1})}
  \MOOJointRow{\{C_{2\perp}\Theta\mathbin{\Vert} C_{6}^{-}\}}{(\frac{-n_{x}-\sqrt{3} n_{y}}{2},\frac{\sqrt{3} n_{x}-n_{y}}{2},-n_{z})}{A}{-B}{(\frac{\sqrt{3} P_{2}+P_{3}}{2},\frac{P_{2}-\sqrt{3} P_{3}}{2},P_{1})}{(\frac{-\sqrt{3} M_{2}-M_{3}}{2},\frac{-M_{2}+\sqrt{3} M_{3}}{2},-M_{1})}
  \MOOJointRow{\{C_{2\perp}\Theta\mathbin{\Vert} C_{6}^{+}\}}{(\frac{-n_{x}+\sqrt{3} n_{y}}{2},\frac{-\sqrt{3} n_{x}-n_{y}}{2},-n_{z})}{A}{-B}{(\frac{-\sqrt{3} P_{2}+P_{3}}{2},\frac{P_{2}+\sqrt{3} P_{3}}{2},P_{1})}{(\frac{\sqrt{3} M_{2}-M_{3}}{2},\frac{-M_{2}-\sqrt{3} M_{3}}{2},-M_{1})}
  \MOOJointRow{\{C_{2\perp}\mathbin{\Vert} \sigma_{v3}\}}{(\frac{-n_{x}+\sqrt{3} n_{y}}{2},\frac{\sqrt{3} n_{x}+n_{y}}{2},n_{z})}{-A}{-B}{(\frac{\sqrt{3} P_{2}-P_{3}}{2},\frac{P_{2}+\sqrt{3} P_{3}}{2},P_{1})}{(\frac{-\sqrt{3} M_{2}+M_{3}}{2},\frac{-M_{2}-\sqrt{3} M_{3}}{2},-M_{1})}
  \MOOJointRow{\{C_{2\perp}\mathbin{\Vert} \sigma_{y}\}}{(n_{x},-n_{y},n_{z})}{-A}{-B}{(P_{3},-P_{2},P_{1})}{(-M_{3},M_{2},-M_{1})}
  \MOOJointRow{\{C_{2\perp}\mathbin{\Vert} \sigma_{v2}\}}{(\frac{-n_{x}-\sqrt{3} n_{y}}{2},\frac{-\sqrt{3} n_{x}+n_{y}}{2},n_{z})}{-A}{-B}{(\frac{-\sqrt{3} P_{2}-P_{3}}{2},\frac{P_{2}-\sqrt{3} P_{3}}{2},P_{1})}{(\frac{\sqrt{3} M_{2}+M_{3}}{2},\frac{-M_{2}+\sqrt{3} M_{3}}{2},-M_{1})}
  \MOOJointRow{\{C_{2\perp}\mathbin{\Vert} \sigma_{d3}\}}{(\frac{n_{x}-\sqrt{3} n_{y}}{2},\frac{-\sqrt{3} n_{x}-n_{y}}{2},n_{z})}{-A}{-B}{(\frac{-\sqrt{3} P_{2}+P_{3}}{2},\frac{-P_{2}-\sqrt{3} P_{3}}{2},P_{1})}{(\frac{\sqrt{3} M_{2}-M_{3}}{2},\frac{M_{2}+\sqrt{3} M_{3}}{2},-M_{1})}
  \MOOJointRow{\{C_{2\perp}\mathbin{\Vert} \sigma_{x}\}}{(-n_{x},n_{y},n_{z})}{-A}{-B}{(-P_{3},P_{2},P_{1})}{(M_{3},-M_{2},-M_{1})}
  \MOOJointRow{\{C_{2\perp}\mathbin{\Vert} \sigma_{d2}\}}{(\frac{n_{x}+\sqrt{3} n_{y}}{2},\frac{\sqrt{3} n_{x}-n_{y}}{2},n_{z})}{-A}{-B}{(\frac{\sqrt{3} P_{2}+P_{3}}{2},\frac{-P_{2}+\sqrt{3} P_{3}}{2},P_{1})}{(\frac{-\sqrt{3} M_{2}-M_{3}}{2},\frac{M_{2}-\sqrt{3} M_{3}}{2},-M_{1})}
}
\MOOJointEndTable

\MOOJointTable{Wyckoff MOOs and tensorial forms for \mbox{\texttt{183.1.2.2.L}}, \mbox{\texttt{184.1.2.2.L}}, \mbox{\texttt{185.1.2.3.L}}, \mbox{\texttt{186.1.2.2.L}}}{tab:magnetic-orientation-137,tab:moo-responses-137}
\MOOJointClass{2}{a}{\(G_{a}=\bigl\{\)\(\{E\mathbin{\Vert} E\}\),\allowbreak{} \(\{E\mathbin{\Vert} C_{3}^{+}\}\),\allowbreak{} \(\{E\mathbin{\Vert} C_{3}^{-}\}\),\allowbreak{} \(\{\Theta\mathbin{\Vert} C_{2z}\}\),\allowbreak{} \(\{\Theta\mathbin{\Vert} C_{6}^{-}\}\),\allowbreak{} \(\{\Theta\mathbin{\Vert} C_{6}^{+}\}\),\allowbreak{} \(\{C_{2\perp}\Theta\mathbin{\Vert} \sigma_{d3}\}\),\allowbreak{} \(\{C_{2\perp}\Theta\mathbin{\Vert} \sigma_{x}\}\),\allowbreak{} \(\{C_{2\perp}\Theta\mathbin{\Vert} \sigma_{d2}\}\),\allowbreak{} \(\{C_{2\perp}\mathbin{\Vert} \sigma_{v3}\}\),\allowbreak{} \(\{C_{2\perp}\mathbin{\Vert} \sigma_{y}\}\),\allowbreak{} \(\{C_{2\perp}\mathbin{\Vert} \sigma_{v2}\}\)\(\bigr\}\)}{
  \MOOJointRow{\{E\mathbin{\Vert} E\}}{(0,0,1)}{0}{0}{(0,0,P_{1})}{(0,0,0)}
  \MOOJointRow{\{E\mathbin{\Vert} \sigma_{d3}\}}{(0,0,-1)}{0}{0}{(0,0,P_{1})}{(0,0,0)}
}
\MOOJointClass{6}{b}{\(G_{b}=\bigl\{\)\(\{E\mathbin{\Vert} E\}\),\allowbreak{} \(\{E\mathbin{\Vert} \sigma_{d3}\}\),\allowbreak{} \(\{C_{2\perp}\mathbin{\Vert} C_{2z}\}\),\allowbreak{} \(\{C_{2\perp}\mathbin{\Vert} \sigma_{v3}\}\)\(\bigr\}\)}{
  \MOOJointRow{\{E\mathbin{\Vert} E\}}{(1,\sqrt{3},0)}{0}{0}{(0,0,P_{1})}{(0,0,0)}
  \MOOJointRow{\{E\mathbin{\Vert} C_{3}^{+}\}}{(-2,0,0)}{0}{0}{(0,0,P_{1})}{(0,0,0)}
  \MOOJointRow{\{E\mathbin{\Vert} C_{3}^{-}\}}{(1,-\sqrt{3},0)}{0}{0}{(0,0,P_{1})}{(0,0,0)}
  \MOOJointRow{\{\Theta\mathbin{\Vert} C_{2z}\}}{(-1,-\sqrt{3},0)}{0}{0}{(0,0,P_{1})}{(0,0,0)}
  \MOOJointRow{\{\Theta\mathbin{\Vert} C_{6}^{-}\}}{(2,0,0)}{0}{0}{(0,0,P_{1})}{(0,0,0)}
  \MOOJointRow{\{\Theta\mathbin{\Vert} C_{6}^{+}\}}{(-1,\sqrt{3},0)}{0}{0}{(0,0,P_{1})}{(0,0,0)}
}
\MOOJointClass{6}{c}{\(G_{c}=\bigl\{\)\(\{E\mathbin{\Vert} E\}\),\allowbreak{} \(\{\Theta\mathbin{\Vert} \sigma_{v3}\}\),\allowbreak{} \(\{C_{2\perp}\Theta\mathbin{\Vert} \sigma_{d3}\}\),\allowbreak{} \(\{C_{2\perp}\mathbin{\Vert} C_{2z}\}\)\(\bigr\}\)}{
  \MOOJointRow{\{E\mathbin{\Vert} E\}}{(\sqrt{3},-1,0)}{0}{B}{(0,0,P_{1})}{(0,0,M_{1})}
  \MOOJointRow{\{E\mathbin{\Vert} C_{3}^{+}\}}{(0,2,0)}{0}{B}{(0,0,P_{1})}{(0,0,M_{1})}
  \MOOJointRow{\{E\mathbin{\Vert} C_{3}^{-}\}}{(-\sqrt{3},-1,0)}{0}{B}{(0,0,P_{1})}{(0,0,M_{1})}
  \MOOJointRow{\{E\mathbin{\Vert} \sigma_{d3}\}}{(-\sqrt{3},1,0)}{0}{-B}{(0,0,P_{1})}{(0,0,-M_{1})}
  \MOOJointRow{\{E\mathbin{\Vert} \sigma_{x}\}}{(\sqrt{3},1,0)}{0}{-B}{(0,0,P_{1})}{(0,0,-M_{1})}
  \MOOJointRow{\{E\mathbin{\Vert} \sigma_{d2}\}}{(0,-2,0)}{0}{-B}{(0,0,P_{1})}{(0,0,-M_{1})}
}
\MOOJointClass{12}{d}{\(G_{d}=\bigl\{\)\(\{E\mathbin{\Vert} E\}\),\allowbreak{} \(\{C_{2\perp}\mathbin{\Vert} C_{2z}\}\)\(\bigr\}\)}{
  \MOOJointRow{\{E\mathbin{\Vert} E\}}{(n_{x},n_{y},0)}{A}{B}{(0,0,P_{1})}{(0,0,M_{1})}
  \MOOJointRow{\{E\mathbin{\Vert} C_{3}^{+}\}}{(\frac{-n_{x}-\sqrt{3} n_{y}}{2},\frac{\sqrt{3} n_{x}-n_{y}}{2},0)}{A}{B}{(0,0,P_{1})}{(0,0,M_{1})}
  \MOOJointRow{\{E\mathbin{\Vert} C_{3}^{-}\}}{(\frac{-n_{x}+\sqrt{3} n_{y}}{2},\frac{-\sqrt{3} n_{x}-n_{y}}{2},0)}{A}{B}{(0,0,P_{1})}{(0,0,M_{1})}
  \MOOJointRow{\{E\mathbin{\Vert} \sigma_{d3}\}}{(\frac{-n_{x}+\sqrt{3} n_{y}}{2},\frac{\sqrt{3} n_{x}+n_{y}}{2},0)}{-A}{-B}{(0,0,P_{1})}{(0,0,-M_{1})}
  \MOOJointRow{\{E\mathbin{\Vert} \sigma_{x}\}}{(n_{x},-n_{y},0)}{-A}{-B}{(0,0,P_{1})}{(0,0,-M_{1})}
  \MOOJointRow{\{E\mathbin{\Vert} \sigma_{d2}\}}{(\frac{-n_{x}-\sqrt{3} n_{y}}{2},\frac{-\sqrt{3} n_{x}+n_{y}}{2},0)}{-A}{-B}{(0,0,P_{1})}{(0,0,-M_{1})}
  \MOOJointRow{\{\Theta\mathbin{\Vert} C_{2z}\}}{(-n_{x},-n_{y},0)}{A}{-B}{(0,0,P_{1})}{(0,0,-M_{1})}
  \MOOJointRow{\{\Theta\mathbin{\Vert} C_{6}^{-}\}}{(\frac{n_{x}+\sqrt{3} n_{y}}{2},\frac{-\sqrt{3} n_{x}+n_{y}}{2},0)}{A}{-B}{(0,0,P_{1})}{(0,0,-M_{1})}
  \MOOJointRow{\{\Theta\mathbin{\Vert} C_{6}^{+}\}}{(\frac{n_{x}-\sqrt{3} n_{y}}{2},\frac{\sqrt{3} n_{x}+n_{y}}{2},0)}{A}{-B}{(0,0,P_{1})}{(0,0,-M_{1})}
  \MOOJointRow{\{\Theta\mathbin{\Vert} \sigma_{v3}\}}{(\frac{n_{x}-\sqrt{3} n_{y}}{2},\frac{-\sqrt{3} n_{x}-n_{y}}{2},0)}{-A}{B}{(0,0,P_{1})}{(0,0,M_{1})}
  \MOOJointRow{\{\Theta\mathbin{\Vert} \sigma_{y}\}}{(-n_{x},n_{y},0)}{-A}{B}{(0,0,P_{1})}{(0,0,M_{1})}
  \MOOJointRow{\{\Theta\mathbin{\Vert} \sigma_{v2}\}}{(\frac{n_{x}+\sqrt{3} n_{y}}{2},\frac{\sqrt{3} n_{x}-n_{y}}{2},0)}{-A}{B}{(0,0,P_{1})}{(0,0,M_{1})}
}
\MOOJointClass{12}{e}{\(G_{e}=\bigl\{\)\(\{E\mathbin{\Vert} E\}\),\allowbreak{} \(\{C_{2\perp}\Theta\mathbin{\Vert} \sigma_{d3}\}\)\(\bigr\}\)}{
  \MOOJointRow{\{E\mathbin{\Vert} E\}}{(\sqrt{3} n_{x},-n_{x},n_{z})}{0}{B}{(-\sqrt{3} P_{2},P_{2},P_{1})}{(-\sqrt{3} M_{2},M_{2},M_{1})}
  \MOOJointRow{\{E\mathbin{\Vert} C_{3}^{+}\}}{(0,2 n_{x},n_{z})}{0}{B}{(0,-2 P_{2},P_{1})}{(0,-2 M_{2},M_{1})}
  \MOOJointRow{\{E\mathbin{\Vert} C_{3}^{-}\}}{(-\sqrt{3} n_{x},-n_{x},n_{z})}{0}{B}{(\sqrt{3} P_{2},P_{2},P_{1})}{(\sqrt{3} M_{2},M_{2},M_{1})}
  \MOOJointRow{\{E\mathbin{\Vert} \sigma_{d3}\}}{(-\sqrt{3} n_{x},n_{x},-n_{z})}{0}{-B}{(-\sqrt{3} P_{2},P_{2},P_{1})}{(\sqrt{3} M_{2},-M_{2},-M_{1})}
  \MOOJointRow{\{E\mathbin{\Vert} \sigma_{x}\}}{(\sqrt{3} n_{x},n_{x},-n_{z})}{0}{-B}{(\sqrt{3} P_{2},P_{2},P_{1})}{(-\sqrt{3} M_{2},-M_{2},-M_{1})}
  \MOOJointRow{\{E\mathbin{\Vert} \sigma_{d2}\}}{(0,-2 n_{x},-n_{z})}{0}{-B}{(0,-2 P_{2},P_{1})}{(0,2 M_{2},-M_{1})}
  \MOOJointRow{\{\Theta\mathbin{\Vert} C_{2z}\}}{(-\sqrt{3} n_{x},n_{x},n_{z})}{0}{-B}{(\sqrt{3} P_{2},-P_{2},P_{1})}{(-\sqrt{3} M_{2},M_{2},-M_{1})}
  \MOOJointRow{\{\Theta\mathbin{\Vert} C_{6}^{-}\}}{(0,-2 n_{x},n_{z})}{0}{-B}{(0,2 P_{2},P_{1})}{(0,-2 M_{2},-M_{1})}
  \MOOJointRow{\{\Theta\mathbin{\Vert} C_{6}^{+}\}}{(\sqrt{3} n_{x},n_{x},n_{z})}{0}{-B}{(-\sqrt{3} P_{2},-P_{2},P_{1})}{(\sqrt{3} M_{2},M_{2},-M_{1})}
  \MOOJointRow{\{\Theta\mathbin{\Vert} \sigma_{v3}\}}{(\sqrt{3} n_{x},-n_{x},-n_{z})}{0}{B}{(\sqrt{3} P_{2},-P_{2},P_{1})}{(\sqrt{3} M_{2},-M_{2},M_{1})}
  \MOOJointRow{\{\Theta\mathbin{\Vert} \sigma_{y}\}}{(-\sqrt{3} n_{x},-n_{x},-n_{z})}{0}{B}{(-\sqrt{3} P_{2},-P_{2},P_{1})}{(-\sqrt{3} M_{2},-M_{2},M_{1})}
  \MOOJointRow{\{\Theta\mathbin{\Vert} \sigma_{v2}\}}{(0,2 n_{x},-n_{z})}{0}{B}{(0,2 P_{2},P_{1})}{(0,2 M_{2},M_{1})}
}
\MOOJointClass{12}{f}{\(G_{f}=\bigl\{\)\(\{E\mathbin{\Vert} E\}\),\allowbreak{} \(\{C_{2\perp}\mathbin{\Vert} \sigma_{v3}\}\)\(\bigr\}\)}{
  \MOOJointRow{\{E\mathbin{\Vert} E\}}{(n_{x},\sqrt{3} n_{x},n_{z})}{0}{0}{(\frac{P_{2}}{\sqrt{3}},P_{2},P_{1})}{(-\sqrt{3} M_{1},M_{1},0)}
  \MOOJointRow{\{E\mathbin{\Vert} C_{3}^{+}\}}{(-2 n_{x},0,n_{z})}{0}{0}{(\frac{-2 P_{2}}{\sqrt{3}},0,P_{1})}{(0,-2 M_{1},0)}
  \MOOJointRow{\{E\mathbin{\Vert} C_{3}^{-}\}}{(n_{x},-\sqrt{3} n_{x},n_{z})}{0}{0}{(\frac{P_{2}}{\sqrt{3}},-P_{2},P_{1})}{(\sqrt{3} M_{1},M_{1},0)}
  \MOOJointRow{\{E\mathbin{\Vert} \sigma_{d3}\}}{(n_{x},\sqrt{3} n_{x},-n_{z})}{0}{0}{(-\frac{P_{2}}{\sqrt{3}},-P_{2},P_{1})}{(\sqrt{3} M_{1},-M_{1},0)}
  \MOOJointRow{\{E\mathbin{\Vert} \sigma_{x}\}}{(n_{x},-\sqrt{3} n_{x},-n_{z})}{0}{0}{(-\frac{P_{2}}{\sqrt{3}},P_{2},P_{1})}{(-\sqrt{3} M_{1},-M_{1},0)}
  \MOOJointRow{\{E\mathbin{\Vert} \sigma_{d2}\}}{(-2 n_{x},0,-n_{z})}{0}{0}{(\frac{2 P_{2}}{\sqrt{3}},0,P_{1})}{(0,2 M_{1},0)}
  \MOOJointRow{\{\Theta\mathbin{\Vert} C_{2z}\}}{(-n_{x},-\sqrt{3} n_{x},n_{z})}{0}{0}{(-\frac{P_{2}}{\sqrt{3}},-P_{2},P_{1})}{(-\sqrt{3} M_{1},M_{1},0)}
  \MOOJointRow{\{\Theta\mathbin{\Vert} C_{6}^{-}\}}{(2 n_{x},0,n_{z})}{0}{0}{(\frac{2 P_{2}}{\sqrt{3}},0,P_{1})}{(0,-2 M_{1},0)}
  \MOOJointRow{\{\Theta\mathbin{\Vert} C_{6}^{+}\}}{(-n_{x},\sqrt{3} n_{x},n_{z})}{0}{0}{(-\frac{P_{2}}{\sqrt{3}},P_{2},P_{1})}{(\sqrt{3} M_{1},M_{1},0)}
  \MOOJointRow{\{\Theta\mathbin{\Vert} \sigma_{v3}\}}{(-n_{x},-\sqrt{3} n_{x},-n_{z})}{0}{0}{(\frac{P_{2}}{\sqrt{3}},P_{2},P_{1})}{(\sqrt{3} M_{1},-M_{1},0)}
  \MOOJointRow{\{\Theta\mathbin{\Vert} \sigma_{y}\}}{(-n_{x},\sqrt{3} n_{x},-n_{z})}{0}{0}{(\frac{P_{2}}{\sqrt{3}},-P_{2},P_{1})}{(-\sqrt{3} M_{1},-M_{1},0)}
  \MOOJointRow{\{\Theta\mathbin{\Vert} \sigma_{v2}\}}{(2 n_{x},0,-n_{z})}{0}{0}{(\frac{-2 P_{2}}{\sqrt{3}},0,P_{1})}{(0,2 M_{1},0)}
}
\MOOJointClass{24}{g}{\(G_{g}=\bigl\{\)\(\{E\mathbin{\Vert} E\}\)\(\bigr\}\)}{
  \MOOJointRow{\{E\mathbin{\Vert} E\}}{(n_{x},n_{y},n_{z})}{A}{B}{(P_{3},P_{2},P_{1})}{(M_{3},M_{2},M_{1})}
  \MOOJointRow{\{E\mathbin{\Vert} C_{3}^{+}\}}{(\frac{-n_{x}-\sqrt{3} n_{y}}{2},\frac{\sqrt{3} n_{x}-n_{y}}{2},n_{z})}{A}{B}{(\frac{-\sqrt{3} P_{2}-P_{3}}{2},\frac{-P_{2}+\sqrt{3} P_{3}}{2},P_{1})}{(\frac{-\sqrt{3} M_{2}-M_{3}}{2},\frac{-M_{2}+\sqrt{3} M_{3}}{2},M_{1})}
  \MOOJointRow{\{E\mathbin{\Vert} C_{3}^{-}\}}{(\frac{-n_{x}+\sqrt{3} n_{y}}{2},\frac{-\sqrt{3} n_{x}-n_{y}}{2},n_{z})}{A}{B}{(\frac{\sqrt{3} P_{2}-P_{3}}{2},\frac{-P_{2}-\sqrt{3} P_{3}}{2},P_{1})}{(\frac{\sqrt{3} M_{2}-M_{3}}{2},\frac{-M_{2}-\sqrt{3} M_{3}}{2},M_{1})}
  \MOOJointRow{\{E\mathbin{\Vert} \sigma_{d3}\}}{(\frac{-n_{x}+\sqrt{3} n_{y}}{2},\frac{\sqrt{3} n_{x}+n_{y}}{2},-n_{z})}{-A}{-B}{(\frac{-\sqrt{3} P_{2}+P_{3}}{2},\frac{-P_{2}-\sqrt{3} P_{3}}{2},P_{1})}{(\frac{\sqrt{3} M_{2}-M_{3}}{2},\frac{M_{2}+\sqrt{3} M_{3}}{2},-M_{1})}
  \MOOJointRow{\{E\mathbin{\Vert} \sigma_{x}\}}{(n_{x},-n_{y},-n_{z})}{-A}{-B}{(-P_{3},P_{2},P_{1})}{(M_{3},-M_{2},-M_{1})}
  \MOOJointRow{\{E\mathbin{\Vert} \sigma_{d2}\}}{(\frac{-n_{x}-\sqrt{3} n_{y}}{2},\frac{-\sqrt{3} n_{x}+n_{y}}{2},-n_{z})}{-A}{-B}{(\frac{\sqrt{3} P_{2}+P_{3}}{2},\frac{-P_{2}+\sqrt{3} P_{3}}{2},P_{1})}{(\frac{-\sqrt{3} M_{2}-M_{3}}{2},\frac{M_{2}-\sqrt{3} M_{3}}{2},-M_{1})}
  \MOOJointRow{\{\Theta\mathbin{\Vert} C_{2z}\}}{(-n_{x},-n_{y},n_{z})}{A}{-B}{(-P_{3},-P_{2},P_{1})}{(M_{3},M_{2},-M_{1})}
  \MOOJointRow{\{\Theta\mathbin{\Vert} C_{6}^{-}\}}{(\frac{n_{x}+\sqrt{3} n_{y}}{2},\frac{-\sqrt{3} n_{x}+n_{y}}{2},n_{z})}{A}{-B}{(\frac{\sqrt{3} P_{2}+P_{3}}{2},\frac{P_{2}-\sqrt{3} P_{3}}{2},P_{1})}{(\frac{-\sqrt{3} M_{2}-M_{3}}{2},\frac{-M_{2}+\sqrt{3} M_{3}}{2},-M_{1})}
  \MOOJointRow{\{\Theta\mathbin{\Vert} C_{6}^{+}\}}{(\frac{n_{x}-\sqrt{3} n_{y}}{2},\frac{\sqrt{3} n_{x}+n_{y}}{2},n_{z})}{A}{-B}{(\frac{-\sqrt{3} P_{2}+P_{3}}{2},\frac{P_{2}+\sqrt{3} P_{3}}{2},P_{1})}{(\frac{\sqrt{3} M_{2}-M_{3}}{2},\frac{-M_{2}-\sqrt{3} M_{3}}{2},-M_{1})}
  \MOOJointRow{\{\Theta\mathbin{\Vert} \sigma_{v3}\}}{(\frac{n_{x}-\sqrt{3} n_{y}}{2},\frac{-\sqrt{3} n_{x}-n_{y}}{2},-n_{z})}{-A}{B}{(\frac{\sqrt{3} P_{2}-P_{3}}{2},\frac{P_{2}+\sqrt{3} P_{3}}{2},P_{1})}{(\frac{\sqrt{3} M_{2}-M_{3}}{2},\frac{M_{2}+\sqrt{3} M_{3}}{2},M_{1})}
  \MOOJointRow{\{\Theta\mathbin{\Vert} \sigma_{y}\}}{(-n_{x},n_{y},-n_{z})}{-A}{B}{(P_{3},-P_{2},P_{1})}{(M_{3},-M_{2},M_{1})}
  \MOOJointRow{\{\Theta\mathbin{\Vert} \sigma_{v2}\}}{(\frac{n_{x}+\sqrt{3} n_{y}}{2},\frac{\sqrt{3} n_{x}-n_{y}}{2},-n_{z})}{-A}{B}{(\frac{-\sqrt{3} P_{2}-P_{3}}{2},\frac{P_{2}-\sqrt{3} P_{3}}{2},P_{1})}{(\frac{-\sqrt{3} M_{2}-M_{3}}{2},\frac{M_{2}-\sqrt{3} M_{3}}{2},M_{1})}
  \MOOJointRow{\{C_{2\perp}\Theta\mathbin{\Vert} E\}}{(-n_{x},-n_{y},-n_{z})}{A}{-B}{(P_{3},P_{2},P_{1})}{(-M_{3},-M_{2},-M_{1})}
  \MOOJointRow{\{C_{2\perp}\Theta\mathbin{\Vert} C_{3}^{+}\}}{(\frac{n_{x}+\sqrt{3} n_{y}}{2},\frac{-\sqrt{3} n_{x}+n_{y}}{2},-n_{z})}{A}{-B}{(\frac{-\sqrt{3} P_{2}-P_{3}}{2},\frac{-P_{2}+\sqrt{3} P_{3}}{2},P_{1})}{(\frac{\sqrt{3} M_{2}+M_{3}}{2},\frac{M_{2}-\sqrt{3} M_{3}}{2},-M_{1})}
  \MOOJointRow{\{C_{2\perp}\Theta\mathbin{\Vert} C_{3}^{-}\}}{(\frac{n_{x}-\sqrt{3} n_{y}}{2},\frac{\sqrt{3} n_{x}+n_{y}}{2},-n_{z})}{A}{-B}{(\frac{\sqrt{3} P_{2}-P_{3}}{2},\frac{-P_{2}-\sqrt{3} P_{3}}{2},P_{1})}{(\frac{-\sqrt{3} M_{2}+M_{3}}{2},\frac{M_{2}+\sqrt{3} M_{3}}{2},-M_{1})}
  \MOOJointRow{\{C_{2\perp}\Theta\mathbin{\Vert} \sigma_{d3}\}}{(\frac{n_{x}-\sqrt{3} n_{y}}{2},\frac{-\sqrt{3} n_{x}-n_{y}}{2},n_{z})}{-A}{B}{(\frac{-\sqrt{3} P_{2}+P_{3}}{2},\frac{-P_{2}-\sqrt{3} P_{3}}{2},P_{1})}{(\frac{-\sqrt{3} M_{2}+M_{3}}{2},\frac{-M_{2}-\sqrt{3} M_{3}}{2},M_{1})}
  \MOOJointRow{\{C_{2\perp}\Theta\mathbin{\Vert} \sigma_{x}\}}{(-n_{x},n_{y},n_{z})}{-A}{B}{(-P_{3},P_{2},P_{1})}{(-M_{3},M_{2},M_{1})}
  \MOOJointRow{\{C_{2\perp}\Theta\mathbin{\Vert} \sigma_{d2}\}}{(\frac{n_{x}+\sqrt{3} n_{y}}{2},\frac{\sqrt{3} n_{x}-n_{y}}{2},n_{z})}{-A}{B}{(\frac{\sqrt{3} P_{2}+P_{3}}{2},\frac{-P_{2}+\sqrt{3} P_{3}}{2},P_{1})}{(\frac{\sqrt{3} M_{2}+M_{3}}{2},\frac{-M_{2}+\sqrt{3} M_{3}}{2},M_{1})}
  \MOOJointRow{\{C_{2\perp}\mathbin{\Vert} C_{2z}\}}{(n_{x},n_{y},-n_{z})}{A}{B}{(-P_{3},-P_{2},P_{1})}{(-M_{3},-M_{2},M_{1})}
  \MOOJointRow{\{C_{2\perp}\mathbin{\Vert} C_{6}^{-}\}}{(\frac{-n_{x}-\sqrt{3} n_{y}}{2},\frac{\sqrt{3} n_{x}-n_{y}}{2},-n_{z})}{A}{B}{(\frac{\sqrt{3} P_{2}+P_{3}}{2},\frac{P_{2}-\sqrt{3} P_{3}}{2},P_{1})}{(\frac{\sqrt{3} M_{2}+M_{3}}{2},\frac{M_{2}-\sqrt{3} M_{3}}{2},M_{1})}
  \MOOJointRow{\{C_{2\perp}\mathbin{\Vert} C_{6}^{+}\}}{(\frac{-n_{x}+\sqrt{3} n_{y}}{2},\frac{-\sqrt{3} n_{x}-n_{y}}{2},-n_{z})}{A}{B}{(\frac{-\sqrt{3} P_{2}+P_{3}}{2},\frac{P_{2}+\sqrt{3} P_{3}}{2},P_{1})}{(\frac{-\sqrt{3} M_{2}+M_{3}}{2},\frac{M_{2}+\sqrt{3} M_{3}}{2},M_{1})}
  \MOOJointRow{\{C_{2\perp}\mathbin{\Vert} \sigma_{v3}\}}{(\frac{-n_{x}+\sqrt{3} n_{y}}{2},\frac{\sqrt{3} n_{x}+n_{y}}{2},n_{z})}{-A}{-B}{(\frac{\sqrt{3} P_{2}-P_{3}}{2},\frac{P_{2}+\sqrt{3} P_{3}}{2},P_{1})}{(\frac{-\sqrt{3} M_{2}+M_{3}}{2},\frac{-M_{2}-\sqrt{3} M_{3}}{2},-M_{1})}
  \MOOJointRow{\{C_{2\perp}\mathbin{\Vert} \sigma_{y}\}}{(n_{x},-n_{y},n_{z})}{-A}{-B}{(P_{3},-P_{2},P_{1})}{(-M_{3},M_{2},-M_{1})}
  \MOOJointRow{\{C_{2\perp}\mathbin{\Vert} \sigma_{v2}\}}{(\frac{-n_{x}-\sqrt{3} n_{y}}{2},\frac{-\sqrt{3} n_{x}+n_{y}}{2},n_{z})}{-A}{-B}{(\frac{-\sqrt{3} P_{2}-P_{3}}{2},\frac{P_{2}-\sqrt{3} P_{3}}{2},P_{1})}{(\frac{\sqrt{3} M_{2}+M_{3}}{2},\frac{-M_{2}+\sqrt{3} M_{3}}{2},-M_{1})}
}
\MOOJointEndTable

\MOOJointTable{Wyckoff MOOs and tensorial forms for \mbox{\texttt{183.1.2.3.L}}, \mbox{\texttt{184.1.2.3.L}}, \mbox{\texttt{185.1.2.2.L}}, \mbox{\texttt{186.1.2.3.L}}}{tab:magnetic-orientation-138,tab:moo-responses-138}
\MOOJointClass{2}{a}{\(G_{a}=\bigl\{\)\(\{E\mathbin{\Vert} E\}\),\allowbreak{} \(\{E\mathbin{\Vert} C_{3}^{+}\}\),\allowbreak{} \(\{E\mathbin{\Vert} C_{3}^{-}\}\),\allowbreak{} \(\{\Theta\mathbin{\Vert} C_{2z}\}\),\allowbreak{} \(\{\Theta\mathbin{\Vert} C_{6}^{-}\}\),\allowbreak{} \(\{\Theta\mathbin{\Vert} C_{6}^{+}\}\),\allowbreak{} \(\{C_{2\perp}\Theta\mathbin{\Vert} \sigma_{v3}\}\),\allowbreak{} \(\{C_{2\perp}\Theta\mathbin{\Vert} \sigma_{y}\}\),\allowbreak{} \(\{C_{2\perp}\Theta\mathbin{\Vert} \sigma_{v2}\}\),\allowbreak{} \(\{C_{2\perp}\mathbin{\Vert} \sigma_{d3}\}\),\allowbreak{} \(\{C_{2\perp}\mathbin{\Vert} \sigma_{x}\}\),\allowbreak{} \(\{C_{2\perp}\mathbin{\Vert} \sigma_{d2}\}\)\(\bigr\}\)}{
  \MOOJointRow{\{E\mathbin{\Vert} E\}}{(0,0,1)}{0}{0}{(0,0,P_{1})}{(0,0,0)}
  \MOOJointRow{\{E\mathbin{\Vert} \sigma_{v3}\}}{(0,0,-1)}{0}{0}{(0,0,P_{1})}{(0,0,0)}
}
\MOOJointClass{6}{b}{\(G_{b}=\bigl\{\)\(\{E\mathbin{\Vert} E\}\),\allowbreak{} \(\{E\mathbin{\Vert} \sigma_{v3}\}\),\allowbreak{} \(\{C_{2\perp}\mathbin{\Vert} C_{2z}\}\),\allowbreak{} \(\{C_{2\perp}\mathbin{\Vert} \sigma_{d3}\}\)\(\bigr\}\)}{
  \MOOJointRow{\{E\mathbin{\Vert} E\}}{(\sqrt{3},-1,0)}{0}{0}{(0,0,P_{1})}{(0,0,0)}
  \MOOJointRow{\{E\mathbin{\Vert} C_{3}^{+}\}}{(0,2,0)}{0}{0}{(0,0,P_{1})}{(0,0,0)}
  \MOOJointRow{\{E\mathbin{\Vert} C_{3}^{-}\}}{(-\sqrt{3},-1,0)}{0}{0}{(0,0,P_{1})}{(0,0,0)}
  \MOOJointRow{\{\Theta\mathbin{\Vert} C_{2z}\}}{(-\sqrt{3},1,0)}{0}{0}{(0,0,P_{1})}{(0,0,0)}
  \MOOJointRow{\{\Theta\mathbin{\Vert} C_{6}^{-}\}}{(0,-2,0)}{0}{0}{(0,0,P_{1})}{(0,0,0)}
  \MOOJointRow{\{\Theta\mathbin{\Vert} C_{6}^{+}\}}{(\sqrt{3},1,0)}{0}{0}{(0,0,P_{1})}{(0,0,0)}
}
\MOOJointClass{6}{c}{\(G_{c}=\bigl\{\)\(\{E\mathbin{\Vert} E\}\),\allowbreak{} \(\{\Theta\mathbin{\Vert} \sigma_{d3}\}\),\allowbreak{} \(\{C_{2\perp}\Theta\mathbin{\Vert} \sigma_{v3}\}\),\allowbreak{} \(\{C_{2\perp}\mathbin{\Vert} C_{2z}\}\)\(\bigr\}\)}{
  \MOOJointRow{\{E\mathbin{\Vert} E\}}{(1,\sqrt{3},0)}{0}{B}{(0,0,P_{1})}{(0,0,M_{1})}
  \MOOJointRow{\{E\mathbin{\Vert} C_{3}^{+}\}}{(-2,0,0)}{0}{B}{(0,0,P_{1})}{(0,0,M_{1})}
  \MOOJointRow{\{E\mathbin{\Vert} C_{3}^{-}\}}{(1,-\sqrt{3},0)}{0}{B}{(0,0,P_{1})}{(0,0,M_{1})}
  \MOOJointRow{\{E\mathbin{\Vert} \sigma_{v3}\}}{(-1,-\sqrt{3},0)}{0}{-B}{(0,0,P_{1})}{(0,0,-M_{1})}
  \MOOJointRow{\{E\mathbin{\Vert} \sigma_{y}\}}{(-1,\sqrt{3},0)}{0}{-B}{(0,0,P_{1})}{(0,0,-M_{1})}
  \MOOJointRow{\{E\mathbin{\Vert} \sigma_{v2}\}}{(2,0,0)}{0}{-B}{(0,0,P_{1})}{(0,0,-M_{1})}
}
\MOOJointClass{12}{d}{\(G_{d}=\bigl\{\)\(\{E\mathbin{\Vert} E\}\),\allowbreak{} \(\{C_{2\perp}\mathbin{\Vert} C_{2z}\}\)\(\bigr\}\)}{
  \MOOJointRow{\{E\mathbin{\Vert} E\}}{(n_{x},n_{y},0)}{A}{B}{(0,0,P_{1})}{(0,0,M_{1})}
  \MOOJointRow{\{E\mathbin{\Vert} C_{3}^{+}\}}{(\frac{-n_{x}-\sqrt{3} n_{y}}{2},\frac{\sqrt{3} n_{x}-n_{y}}{2},0)}{A}{B}{(0,0,P_{1})}{(0,0,M_{1})}
  \MOOJointRow{\{E\mathbin{\Vert} C_{3}^{-}\}}{(\frac{-n_{x}+\sqrt{3} n_{y}}{2},\frac{-\sqrt{3} n_{x}-n_{y}}{2},0)}{A}{B}{(0,0,P_{1})}{(0,0,M_{1})}
  \MOOJointRow{\{E\mathbin{\Vert} \sigma_{v3}\}}{(\frac{n_{x}-\sqrt{3} n_{y}}{2},\frac{-\sqrt{3} n_{x}-n_{y}}{2},0)}{-A}{-B}{(0,0,P_{1})}{(0,0,-M_{1})}
  \MOOJointRow{\{E\mathbin{\Vert} \sigma_{y}\}}{(-n_{x},n_{y},0)}{-A}{-B}{(0,0,P_{1})}{(0,0,-M_{1})}
  \MOOJointRow{\{E\mathbin{\Vert} \sigma_{v2}\}}{(\frac{n_{x}+\sqrt{3} n_{y}}{2},\frac{\sqrt{3} n_{x}-n_{y}}{2},0)}{-A}{-B}{(0,0,P_{1})}{(0,0,-M_{1})}
  \MOOJointRow{\{\Theta\mathbin{\Vert} C_{2z}\}}{(-n_{x},-n_{y},0)}{A}{-B}{(0,0,P_{1})}{(0,0,-M_{1})}
  \MOOJointRow{\{\Theta\mathbin{\Vert} C_{6}^{-}\}}{(\frac{n_{x}+\sqrt{3} n_{y}}{2},\frac{-\sqrt{3} n_{x}+n_{y}}{2},0)}{A}{-B}{(0,0,P_{1})}{(0,0,-M_{1})}
  \MOOJointRow{\{\Theta\mathbin{\Vert} C_{6}^{+}\}}{(\frac{n_{x}-\sqrt{3} n_{y}}{2},\frac{\sqrt{3} n_{x}+n_{y}}{2},0)}{A}{-B}{(0,0,P_{1})}{(0,0,-M_{1})}
  \MOOJointRow{\{\Theta\mathbin{\Vert} \sigma_{d3}\}}{(\frac{-n_{x}+\sqrt{3} n_{y}}{2},\frac{\sqrt{3} n_{x}+n_{y}}{2},0)}{-A}{B}{(0,0,P_{1})}{(0,0,M_{1})}
  \MOOJointRow{\{\Theta\mathbin{\Vert} \sigma_{x}\}}{(n_{x},-n_{y},0)}{-A}{B}{(0,0,P_{1})}{(0,0,M_{1})}
  \MOOJointRow{\{\Theta\mathbin{\Vert} \sigma_{d2}\}}{(\frac{-n_{x}-\sqrt{3} n_{y}}{2},\frac{-\sqrt{3} n_{x}+n_{y}}{2},0)}{-A}{B}{(0,0,P_{1})}{(0,0,M_{1})}
}
\MOOJointClass{12}{e}{\(G_{e}=\bigl\{\)\(\{E\mathbin{\Vert} E\}\),\allowbreak{} \(\{C_{2\perp}\Theta\mathbin{\Vert} \sigma_{v3}\}\)\(\bigr\}\)}{
  \MOOJointRow{\{E\mathbin{\Vert} E\}}{(n_{x},\sqrt{3} n_{x},n_{z})}{0}{B}{(\frac{P_{2}}{\sqrt{3}},P_{2},P_{1})}{(\frac{M_{2}}{\sqrt{3}},M_{2},M_{1})}
  \MOOJointRow{\{E\mathbin{\Vert} C_{3}^{+}\}}{(-2 n_{x},0,n_{z})}{0}{B}{(\frac{-2 P_{2}}{\sqrt{3}},0,P_{1})}{(\frac{-2 M_{2}}{\sqrt{3}},0,M_{1})}
  \MOOJointRow{\{E\mathbin{\Vert} C_{3}^{-}\}}{(n_{x},-\sqrt{3} n_{x},n_{z})}{0}{B}{(\frac{P_{2}}{\sqrt{3}},-P_{2},P_{1})}{(\frac{M_{2}}{\sqrt{3}},-M_{2},M_{1})}
  \MOOJointRow{\{E\mathbin{\Vert} \sigma_{v3}\}}{(-n_{x},-\sqrt{3} n_{x},-n_{z})}{0}{-B}{(\frac{P_{2}}{\sqrt{3}},P_{2},P_{1})}{(-\frac{M_{2}}{\sqrt{3}},-M_{2},-M_{1})}
  \MOOJointRow{\{E\mathbin{\Vert} \sigma_{y}\}}{(-n_{x},\sqrt{3} n_{x},-n_{z})}{0}{-B}{(\frac{P_{2}}{\sqrt{3}},-P_{2},P_{1})}{(-\frac{M_{2}}{\sqrt{3}},M_{2},-M_{1})}
  \MOOJointRow{\{E\mathbin{\Vert} \sigma_{v2}\}}{(2 n_{x},0,-n_{z})}{0}{-B}{(\frac{-2 P_{2}}{\sqrt{3}},0,P_{1})}{(\frac{2 M_{2}}{\sqrt{3}},0,-M_{1})}
  \MOOJointRow{\{\Theta\mathbin{\Vert} C_{2z}\}}{(-n_{x},-\sqrt{3} n_{x},n_{z})}{0}{-B}{(-\frac{P_{2}}{\sqrt{3}},-P_{2},P_{1})}{(\frac{M_{2}}{\sqrt{3}},M_{2},-M_{1})}
  \MOOJointRow{\{\Theta\mathbin{\Vert} C_{6}^{-}\}}{(2 n_{x},0,n_{z})}{0}{-B}{(\frac{2 P_{2}}{\sqrt{3}},0,P_{1})}{(\frac{-2 M_{2}}{\sqrt{3}},0,-M_{1})}
  \MOOJointRow{\{\Theta\mathbin{\Vert} C_{6}^{+}\}}{(-n_{x},\sqrt{3} n_{x},n_{z})}{0}{-B}{(-\frac{P_{2}}{\sqrt{3}},P_{2},P_{1})}{(\frac{M_{2}}{\sqrt{3}},-M_{2},-M_{1})}
  \MOOJointRow{\{\Theta\mathbin{\Vert} \sigma_{d3}\}}{(n_{x},\sqrt{3} n_{x},-n_{z})}{0}{B}{(-\frac{P_{2}}{\sqrt{3}},-P_{2},P_{1})}{(-\frac{M_{2}}{\sqrt{3}},-M_{2},M_{1})}
  \MOOJointRow{\{\Theta\mathbin{\Vert} \sigma_{x}\}}{(n_{x},-\sqrt{3} n_{x},-n_{z})}{0}{B}{(-\frac{P_{2}}{\sqrt{3}},P_{2},P_{1})}{(-\frac{M_{2}}{\sqrt{3}},M_{2},M_{1})}
  \MOOJointRow{\{\Theta\mathbin{\Vert} \sigma_{d2}\}}{(-2 n_{x},0,-n_{z})}{0}{B}{(\frac{2 P_{2}}{\sqrt{3}},0,P_{1})}{(\frac{2 M_{2}}{\sqrt{3}},0,M_{1})}
}
\MOOJointClass{12}{f}{\(G_{f}=\bigl\{\)\(\{E\mathbin{\Vert} E\}\),\allowbreak{} \(\{C_{2\perp}\mathbin{\Vert} \sigma_{d3}\}\)\(\bigr\}\)}{
  \MOOJointRow{\{E\mathbin{\Vert} E\}}{(\sqrt{3} n_{x},-n_{x},n_{z})}{0}{0}{(-\sqrt{3} P_{2},P_{2},P_{1})}{(\frac{M_{1}}{\sqrt{3}},M_{1},0)}
  \MOOJointRow{\{E\mathbin{\Vert} C_{3}^{+}\}}{(0,2 n_{x},n_{z})}{0}{0}{(0,-2 P_{2},P_{1})}{(\frac{-2 M_{1}}{\sqrt{3}},0,0)}
  \MOOJointRow{\{E\mathbin{\Vert} C_{3}^{-}\}}{(-\sqrt{3} n_{x},-n_{x},n_{z})}{0}{0}{(\sqrt{3} P_{2},P_{2},P_{1})}{(\frac{M_{1}}{\sqrt{3}},-M_{1},0)}
  \MOOJointRow{\{E\mathbin{\Vert} \sigma_{v3}\}}{(\sqrt{3} n_{x},-n_{x},-n_{z})}{0}{0}{(\sqrt{3} P_{2},-P_{2},P_{1})}{(-\frac{M_{1}}{\sqrt{3}},-M_{1},0)}
  \MOOJointRow{\{E\mathbin{\Vert} \sigma_{y}\}}{(-\sqrt{3} n_{x},-n_{x},-n_{z})}{0}{0}{(-\sqrt{3} P_{2},-P_{2},P_{1})}{(-\frac{M_{1}}{\sqrt{3}},M_{1},0)}
  \MOOJointRow{\{E\mathbin{\Vert} \sigma_{v2}\}}{(0,2 n_{x},-n_{z})}{0}{0}{(0,2 P_{2},P_{1})}{(\frac{2 M_{1}}{\sqrt{3}},0,0)}
  \MOOJointRow{\{\Theta\mathbin{\Vert} C_{2z}\}}{(-\sqrt{3} n_{x},n_{x},n_{z})}{0}{0}{(\sqrt{3} P_{2},-P_{2},P_{1})}{(\frac{M_{1}}{\sqrt{3}},M_{1},0)}
  \MOOJointRow{\{\Theta\mathbin{\Vert} C_{6}^{-}\}}{(0,-2 n_{x},n_{z})}{0}{0}{(0,2 P_{2},P_{1})}{(\frac{-2 M_{1}}{\sqrt{3}},0,0)}
  \MOOJointRow{\{\Theta\mathbin{\Vert} C_{6}^{+}\}}{(\sqrt{3} n_{x},n_{x},n_{z})}{0}{0}{(-\sqrt{3} P_{2},-P_{2},P_{1})}{(\frac{M_{1}}{\sqrt{3}},-M_{1},0)}
  \MOOJointRow{\{\Theta\mathbin{\Vert} \sigma_{d3}\}}{(-\sqrt{3} n_{x},n_{x},-n_{z})}{0}{0}{(-\sqrt{3} P_{2},P_{2},P_{1})}{(-\frac{M_{1}}{\sqrt{3}},-M_{1},0)}
  \MOOJointRow{\{\Theta\mathbin{\Vert} \sigma_{x}\}}{(\sqrt{3} n_{x},n_{x},-n_{z})}{0}{0}{(\sqrt{3} P_{2},P_{2},P_{1})}{(-\frac{M_{1}}{\sqrt{3}},M_{1},0)}
  \MOOJointRow{\{\Theta\mathbin{\Vert} \sigma_{d2}\}}{(0,-2 n_{x},-n_{z})}{0}{0}{(0,-2 P_{2},P_{1})}{(\frac{2 M_{1}}{\sqrt{3}},0,0)}
}
\MOOJointClass{24}{g}{\(G_{g}=\bigl\{\)\(\{E\mathbin{\Vert} E\}\)\(\bigr\}\)}{
  \MOOJointRow{\{E\mathbin{\Vert} E\}}{(n_{x},n_{y},n_{z})}{A}{B}{(P_{3},P_{2},P_{1})}{(M_{3},M_{2},M_{1})}
  \MOOJointRow{\{E\mathbin{\Vert} C_{3}^{+}\}}{(\frac{-n_{x}-\sqrt{3} n_{y}}{2},\frac{\sqrt{3} n_{x}-n_{y}}{2},n_{z})}{A}{B}{(\frac{-\sqrt{3} P_{2}-P_{3}}{2},\frac{-P_{2}+\sqrt{3} P_{3}}{2},P_{1})}{(\frac{-\sqrt{3} M_{2}-M_{3}}{2},\frac{-M_{2}+\sqrt{3} M_{3}}{2},M_{1})}
  \MOOJointRow{\{E\mathbin{\Vert} C_{3}^{-}\}}{(\frac{-n_{x}+\sqrt{3} n_{y}}{2},\frac{-\sqrt{3} n_{x}-n_{y}}{2},n_{z})}{A}{B}{(\frac{\sqrt{3} P_{2}-P_{3}}{2},\frac{-P_{2}-\sqrt{3} P_{3}}{2},P_{1})}{(\frac{\sqrt{3} M_{2}-M_{3}}{2},\frac{-M_{2}-\sqrt{3} M_{3}}{2},M_{1})}
  \MOOJointRow{\{E\mathbin{\Vert} \sigma_{v3}\}}{(\frac{n_{x}-\sqrt{3} n_{y}}{2},\frac{-\sqrt{3} n_{x}-n_{y}}{2},-n_{z})}{-A}{-B}{(\frac{\sqrt{3} P_{2}-P_{3}}{2},\frac{P_{2}+\sqrt{3} P_{3}}{2},P_{1})}{(\frac{-\sqrt{3} M_{2}+M_{3}}{2},\frac{-M_{2}-\sqrt{3} M_{3}}{2},-M_{1})}
  \MOOJointRow{\{E\mathbin{\Vert} \sigma_{y}\}}{(-n_{x},n_{y},-n_{z})}{-A}{-B}{(P_{3},-P_{2},P_{1})}{(-M_{3},M_{2},-M_{1})}
  \MOOJointRow{\{E\mathbin{\Vert} \sigma_{v2}\}}{(\frac{n_{x}+\sqrt{3} n_{y}}{2},\frac{\sqrt{3} n_{x}-n_{y}}{2},-n_{z})}{-A}{-B}{(\frac{-\sqrt{3} P_{2}-P_{3}}{2},\frac{P_{2}-\sqrt{3} P_{3}}{2},P_{1})}{(\frac{\sqrt{3} M_{2}+M_{3}}{2},\frac{-M_{2}+\sqrt{3} M_{3}}{2},-M_{1})}
  \MOOJointRow{\{\Theta\mathbin{\Vert} C_{2z}\}}{(-n_{x},-n_{y},n_{z})}{A}{-B}{(-P_{3},-P_{2},P_{1})}{(M_{3},M_{2},-M_{1})}
  \MOOJointRow{\{\Theta\mathbin{\Vert} C_{6}^{-}\}}{(\frac{n_{x}+\sqrt{3} n_{y}}{2},\frac{-\sqrt{3} n_{x}+n_{y}}{2},n_{z})}{A}{-B}{(\frac{\sqrt{3} P_{2}+P_{3}}{2},\frac{P_{2}-\sqrt{3} P_{3}}{2},P_{1})}{(\frac{-\sqrt{3} M_{2}-M_{3}}{2},\frac{-M_{2}+\sqrt{3} M_{3}}{2},-M_{1})}
  \MOOJointRow{\{\Theta\mathbin{\Vert} C_{6}^{+}\}}{(\frac{n_{x}-\sqrt{3} n_{y}}{2},\frac{\sqrt{3} n_{x}+n_{y}}{2},n_{z})}{A}{-B}{(\frac{-\sqrt{3} P_{2}+P_{3}}{2},\frac{P_{2}+\sqrt{3} P_{3}}{2},P_{1})}{(\frac{\sqrt{3} M_{2}-M_{3}}{2},\frac{-M_{2}-\sqrt{3} M_{3}}{2},-M_{1})}
  \MOOJointRow{\{\Theta\mathbin{\Vert} \sigma_{d3}\}}{(\frac{-n_{x}+\sqrt{3} n_{y}}{2},\frac{\sqrt{3} n_{x}+n_{y}}{2},-n_{z})}{-A}{B}{(\frac{-\sqrt{3} P_{2}+P_{3}}{2},\frac{-P_{2}-\sqrt{3} P_{3}}{2},P_{1})}{(\frac{-\sqrt{3} M_{2}+M_{3}}{2},\frac{-M_{2}-\sqrt{3} M_{3}}{2},M_{1})}
  \MOOJointRow{\{\Theta\mathbin{\Vert} \sigma_{x}\}}{(n_{x},-n_{y},-n_{z})}{-A}{B}{(-P_{3},P_{2},P_{1})}{(-M_{3},M_{2},M_{1})}
  \MOOJointRow{\{\Theta\mathbin{\Vert} \sigma_{d2}\}}{(\frac{-n_{x}-\sqrt{3} n_{y}}{2},\frac{-\sqrt{3} n_{x}+n_{y}}{2},-n_{z})}{-A}{B}{(\frac{\sqrt{3} P_{2}+P_{3}}{2},\frac{-P_{2}+\sqrt{3} P_{3}}{2},P_{1})}{(\frac{\sqrt{3} M_{2}+M_{3}}{2},\frac{-M_{2}+\sqrt{3} M_{3}}{2},M_{1})}
  \MOOJointRow{\{C_{2\perp}\Theta\mathbin{\Vert} E\}}{(-n_{x},-n_{y},-n_{z})}{A}{-B}{(P_{3},P_{2},P_{1})}{(-M_{3},-M_{2},-M_{1})}
  \MOOJointRow{\{C_{2\perp}\Theta\mathbin{\Vert} C_{3}^{+}\}}{(\frac{n_{x}+\sqrt{3} n_{y}}{2},\frac{-\sqrt{3} n_{x}+n_{y}}{2},-n_{z})}{A}{-B}{(\frac{-\sqrt{3} P_{2}-P_{3}}{2},\frac{-P_{2}+\sqrt{3} P_{3}}{2},P_{1})}{(\frac{\sqrt{3} M_{2}+M_{3}}{2},\frac{M_{2}-\sqrt{3} M_{3}}{2},-M_{1})}
  \MOOJointRow{\{C_{2\perp}\Theta\mathbin{\Vert} C_{3}^{-}\}}{(\frac{n_{x}-\sqrt{3} n_{y}}{2},\frac{\sqrt{3} n_{x}+n_{y}}{2},-n_{z})}{A}{-B}{(\frac{\sqrt{3} P_{2}-P_{3}}{2},\frac{-P_{2}-\sqrt{3} P_{3}}{2},P_{1})}{(\frac{-\sqrt{3} M_{2}+M_{3}}{2},\frac{M_{2}+\sqrt{3} M_{3}}{2},-M_{1})}
  \MOOJointRow{\{C_{2\perp}\Theta\mathbin{\Vert} \sigma_{v3}\}}{(\frac{-n_{x}+\sqrt{3} n_{y}}{2},\frac{\sqrt{3} n_{x}+n_{y}}{2},n_{z})}{-A}{B}{(\frac{\sqrt{3} P_{2}-P_{3}}{2},\frac{P_{2}+\sqrt{3} P_{3}}{2},P_{1})}{(\frac{\sqrt{3} M_{2}-M_{3}}{2},\frac{M_{2}+\sqrt{3} M_{3}}{2},M_{1})}
  \MOOJointRow{\{C_{2\perp}\Theta\mathbin{\Vert} \sigma_{y}\}}{(n_{x},-n_{y},n_{z})}{-A}{B}{(P_{3},-P_{2},P_{1})}{(M_{3},-M_{2},M_{1})}
  \MOOJointRow{\{C_{2\perp}\Theta\mathbin{\Vert} \sigma_{v2}\}}{(\frac{-n_{x}-\sqrt{3} n_{y}}{2},\frac{-\sqrt{3} n_{x}+n_{y}}{2},n_{z})}{-A}{B}{(\frac{-\sqrt{3} P_{2}-P_{3}}{2},\frac{P_{2}-\sqrt{3} P_{3}}{2},P_{1})}{(\frac{-\sqrt{3} M_{2}-M_{3}}{2},\frac{M_{2}-\sqrt{3} M_{3}}{2},M_{1})}
  \MOOJointRow{\{C_{2\perp}\mathbin{\Vert} C_{2z}\}}{(n_{x},n_{y},-n_{z})}{A}{B}{(-P_{3},-P_{2},P_{1})}{(-M_{3},-M_{2},M_{1})}
  \MOOJointRow{\{C_{2\perp}\mathbin{\Vert} C_{6}^{-}\}}{(\frac{-n_{x}-\sqrt{3} n_{y}}{2},\frac{\sqrt{3} n_{x}-n_{y}}{2},-n_{z})}{A}{B}{(\frac{\sqrt{3} P_{2}+P_{3}}{2},\frac{P_{2}-\sqrt{3} P_{3}}{2},P_{1})}{(\frac{\sqrt{3} M_{2}+M_{3}}{2},\frac{M_{2}-\sqrt{3} M_{3}}{2},M_{1})}
  \MOOJointRow{\{C_{2\perp}\mathbin{\Vert} C_{6}^{+}\}}{(\frac{-n_{x}+\sqrt{3} n_{y}}{2},\frac{-\sqrt{3} n_{x}-n_{y}}{2},-n_{z})}{A}{B}{(\frac{-\sqrt{3} P_{2}+P_{3}}{2},\frac{P_{2}+\sqrt{3} P_{3}}{2},P_{1})}{(\frac{-\sqrt{3} M_{2}+M_{3}}{2},\frac{M_{2}+\sqrt{3} M_{3}}{2},M_{1})}
  \MOOJointRow{\{C_{2\perp}\mathbin{\Vert} \sigma_{d3}\}}{(\frac{n_{x}-\sqrt{3} n_{y}}{2},\frac{-\sqrt{3} n_{x}-n_{y}}{2},n_{z})}{-A}{-B}{(\frac{-\sqrt{3} P_{2}+P_{3}}{2},\frac{-P_{2}-\sqrt{3} P_{3}}{2},P_{1})}{(\frac{\sqrt{3} M_{2}-M_{3}}{2},\frac{M_{2}+\sqrt{3} M_{3}}{2},-M_{1})}
  \MOOJointRow{\{C_{2\perp}\mathbin{\Vert} \sigma_{x}\}}{(-n_{x},n_{y},n_{z})}{-A}{-B}{(-P_{3},P_{2},P_{1})}{(M_{3},-M_{2},-M_{1})}
  \MOOJointRow{\{C_{2\perp}\mathbin{\Vert} \sigma_{d2}\}}{(\frac{n_{x}+\sqrt{3} n_{y}}{2},\frac{\sqrt{3} n_{x}-n_{y}}{2},n_{z})}{-A}{-B}{(\frac{\sqrt{3} P_{2}+P_{3}}{2},\frac{-P_{2}+\sqrt{3} P_{3}}{2},P_{1})}{(\frac{-\sqrt{3} M_{2}-M_{3}}{2},\frac{M_{2}-\sqrt{3} M_{3}}{2},-M_{1})}
}
\MOOJointEndTable

\MOOJointTable{Wyckoff MOOs and tensorial forms for \mbox{\texttt{183.2.1.1.L}}, \mbox{\texttt{183.2.1.2.L}}, \mbox{\texttt{183.2.1.3.L}}, \mbox{\texttt{183.2.1.4.L}}}{tab:magnetic-orientation-139,tab:moo-responses-139}
\MOOJointClass{2}{a}{\(G_{a}=\bigl\{\)\(\{E\mathbin{\Vert} E\}\),\allowbreak{} \(\{E\mathbin{\Vert} C_{3}^{+}\}\),\allowbreak{} \(\{E\mathbin{\Vert} C_{3}^{-}\}\),\allowbreak{} \(\{E\mathbin{\Vert} C_{2z}\}\),\allowbreak{} \(\{E\mathbin{\Vert} C_{6}^{-}\}\),\allowbreak{} \(\{E\mathbin{\Vert} C_{6}^{+}\}\),\allowbreak{} \(\{\Theta\mathbin{\Vert} E\}\),\allowbreak{} \(\{\Theta\mathbin{\Vert} C_{3}^{+}\}\),\allowbreak{} \(\{\Theta\mathbin{\Vert} C_{3}^{-}\}\),\allowbreak{} \(\{\Theta\mathbin{\Vert} C_{2z}\}\),\allowbreak{} \(\{\Theta\mathbin{\Vert} C_{6}^{-}\}\),\allowbreak{} \(\{\Theta\mathbin{\Vert} C_{6}^{+}\}\),\allowbreak{} \(\{C_{2\perp}\Theta\mathbin{\Vert} \sigma_{v3}\}\),\allowbreak{} \(\{C_{2\perp}\Theta\mathbin{\Vert} \sigma_{y}\}\),\allowbreak{} \(\{C_{2\perp}\Theta\mathbin{\Vert} \sigma_{v2}\}\),\allowbreak{} \(\{C_{2\perp}\Theta\mathbin{\Vert} \sigma_{d3}\}\),\allowbreak{} \(\{C_{2\perp}\Theta\mathbin{\Vert} \sigma_{x}\}\),\allowbreak{} \(\{C_{2\perp}\Theta\mathbin{\Vert} \sigma_{d2}\}\),\allowbreak{} \(\{C_{2\perp}\mathbin{\Vert} \sigma_{v3}\}\),\allowbreak{} \(\{C_{2\perp}\mathbin{\Vert} \sigma_{y}\}\),\allowbreak{} \(\{C_{2\perp}\mathbin{\Vert} \sigma_{v2}\}\),\allowbreak{} \(\{C_{2\perp}\mathbin{\Vert} \sigma_{d3}\}\),\allowbreak{} \(\{C_{2\perp}\mathbin{\Vert} \sigma_{x}\}\),\allowbreak{} \(\{C_{2\perp}\mathbin{\Vert} \sigma_{d2}\}\)\(\bigr\}\)}{
  \MOOJointRow{\{E\mathbin{\Vert} E\}}{(0,0,1)}{0}{0}{(0,0,P_{1})}{(0,0,0)}
  \MOOJointRow{\{E\mathbin{\Vert} \sigma_{v3}\}}{(0,0,-1)}{0}{0}{(0,0,P_{1})}{(0,0,0)}
}
\MOOJointClass{6}{b}{\(G_{b}=\bigl\{\)\(\{E\mathbin{\Vert} E\}\),\allowbreak{} \(\{E\mathbin{\Vert} \sigma_{v3}\}\),\allowbreak{} \(\{\Theta\mathbin{\Vert} E\}\),\allowbreak{} \(\{\Theta\mathbin{\Vert} \sigma_{v3}\}\),\allowbreak{} \(\{C_{2\perp}\Theta\mathbin{\Vert} C_{2z}\}\),\allowbreak{} \(\{C_{2\perp}\Theta\mathbin{\Vert} \sigma_{d3}\}\),\allowbreak{} \(\{C_{2\perp}\mathbin{\Vert} C_{2z}\}\),\allowbreak{} \(\{C_{2\perp}\mathbin{\Vert} \sigma_{d3}\}\)\(\bigr\}\)}{
  \MOOJointRow{\{E\mathbin{\Vert} E\}}{(\sqrt{3},-1,0)}{0}{0}{(0,0,P_{1})}{(0,0,0)}
  \MOOJointRow{\{E\mathbin{\Vert} C_{3}^{+}\}}{(0,2,0)}{0}{0}{(0,0,P_{1})}{(0,0,0)}
  \MOOJointRow{\{E\mathbin{\Vert} C_{3}^{-}\}}{(-\sqrt{3},-1,0)}{0}{0}{(0,0,P_{1})}{(0,0,0)}
  \MOOJointRow{\{E\mathbin{\Vert} C_{2z}\}}{(-\sqrt{3},1,0)}{0}{0}{(0,0,P_{1})}{(0,0,0)}
  \MOOJointRow{\{E\mathbin{\Vert} C_{6}^{-}\}}{(0,-2,0)}{0}{0}{(0,0,P_{1})}{(0,0,0)}
  \MOOJointRow{\{E\mathbin{\Vert} C_{6}^{+}\}}{(\sqrt{3},1,0)}{0}{0}{(0,0,P_{1})}{(0,0,0)}
}
\MOOJointClass{6}{c}{\(G_{c}=\bigl\{\)\(\{E\mathbin{\Vert} E\}\),\allowbreak{} \(\{E\mathbin{\Vert} \sigma_{d3}\}\),\allowbreak{} \(\{\Theta\mathbin{\Vert} E\}\),\allowbreak{} \(\{\Theta\mathbin{\Vert} \sigma_{d3}\}\),\allowbreak{} \(\{C_{2\perp}\Theta\mathbin{\Vert} C_{2z}\}\),\allowbreak{} \(\{C_{2\perp}\Theta\mathbin{\Vert} \sigma_{v3}\}\),\allowbreak{} \(\{C_{2\perp}\mathbin{\Vert} C_{2z}\}\),\allowbreak{} \(\{C_{2\perp}\mathbin{\Vert} \sigma_{v3}\}\)\(\bigr\}\)}{
  \MOOJointRow{\{E\mathbin{\Vert} E\}}{(1,\sqrt{3},0)}{0}{0}{(0,0,P_{1})}{(0,0,0)}
  \MOOJointRow{\{E\mathbin{\Vert} C_{3}^{+}\}}{(-2,0,0)}{0}{0}{(0,0,P_{1})}{(0,0,0)}
  \MOOJointRow{\{E\mathbin{\Vert} C_{3}^{-}\}}{(1,-\sqrt{3},0)}{0}{0}{(0,0,P_{1})}{(0,0,0)}
  \MOOJointRow{\{E\mathbin{\Vert} C_{2z}\}}{(-1,-\sqrt{3},0)}{0}{0}{(0,0,P_{1})}{(0,0,0)}
  \MOOJointRow{\{E\mathbin{\Vert} C_{6}^{-}\}}{(2,0,0)}{0}{0}{(0,0,P_{1})}{(0,0,0)}
  \MOOJointRow{\{E\mathbin{\Vert} C_{6}^{+}\}}{(-1,\sqrt{3},0)}{0}{0}{(0,0,P_{1})}{(0,0,0)}
}
\MOOJointClass{12}{d}{\(G_{d}=\bigl\{\)\(\{E\mathbin{\Vert} E\}\),\allowbreak{} \(\{\Theta\mathbin{\Vert} E\}\),\allowbreak{} \(\{C_{2\perp}\Theta\mathbin{\Vert} C_{2z}\}\),\allowbreak{} \(\{C_{2\perp}\mathbin{\Vert} C_{2z}\}\)\(\bigr\}\)}{
  \MOOJointRow{\{E\mathbin{\Vert} E\}}{(n_{x},n_{y},0)}{A}{0}{(0,0,P_{1})}{(0,0,0)}
  \MOOJointRow{\{E\mathbin{\Vert} C_{3}^{+}\}}{(\frac{-n_{x}-\sqrt{3} n_{y}}{2},\frac{\sqrt{3} n_{x}-n_{y}}{2},0)}{A}{0}{(0,0,P_{1})}{(0,0,0)}
  \MOOJointRow{\{E\mathbin{\Vert} C_{3}^{-}\}}{(\frac{-n_{x}+\sqrt{3} n_{y}}{2},\frac{-\sqrt{3} n_{x}-n_{y}}{2},0)}{A}{0}{(0,0,P_{1})}{(0,0,0)}
  \MOOJointRow{\{E\mathbin{\Vert} C_{2z}\}}{(-n_{x},-n_{y},0)}{A}{0}{(0,0,P_{1})}{(0,0,0)}
  \MOOJointRow{\{E\mathbin{\Vert} C_{6}^{-}\}}{(\frac{n_{x}+\sqrt{3} n_{y}}{2},\frac{-\sqrt{3} n_{x}+n_{y}}{2},0)}{A}{0}{(0,0,P_{1})}{(0,0,0)}
  \MOOJointRow{\{E\mathbin{\Vert} C_{6}^{+}\}}{(\frac{n_{x}-\sqrt{3} n_{y}}{2},\frac{\sqrt{3} n_{x}+n_{y}}{2},0)}{A}{0}{(0,0,P_{1})}{(0,0,0)}
  \MOOJointRow{\{E\mathbin{\Vert} \sigma_{v3}\}}{(\frac{n_{x}-\sqrt{3} n_{y}}{2},\frac{-\sqrt{3} n_{x}-n_{y}}{2},0)}{-A}{0}{(0,0,P_{1})}{(0,0,0)}
  \MOOJointRow{\{E\mathbin{\Vert} \sigma_{y}\}}{(-n_{x},n_{y},0)}{-A}{0}{(0,0,P_{1})}{(0,0,0)}
  \MOOJointRow{\{E\mathbin{\Vert} \sigma_{v2}\}}{(\frac{n_{x}+\sqrt{3} n_{y}}{2},\frac{\sqrt{3} n_{x}-n_{y}}{2},0)}{-A}{0}{(0,0,P_{1})}{(0,0,0)}
  \MOOJointRow{\{E\mathbin{\Vert} \sigma_{d3}\}}{(\frac{-n_{x}+\sqrt{3} n_{y}}{2},\frac{\sqrt{3} n_{x}+n_{y}}{2},0)}{-A}{0}{(0,0,P_{1})}{(0,0,0)}
  \MOOJointRow{\{E\mathbin{\Vert} \sigma_{x}\}}{(n_{x},-n_{y},0)}{-A}{0}{(0,0,P_{1})}{(0,0,0)}
  \MOOJointRow{\{E\mathbin{\Vert} \sigma_{d2}\}}{(\frac{-n_{x}-\sqrt{3} n_{y}}{2},\frac{-\sqrt{3} n_{x}+n_{y}}{2},0)}{-A}{0}{(0,0,P_{1})}{(0,0,0)}
}
\MOOJointClass{12}{e}{\(G_{e}=\bigl\{\)\(\{E\mathbin{\Vert} E\}\),\allowbreak{} \(\{\Theta\mathbin{\Vert} E\}\),\allowbreak{} \(\{C_{2\perp}\Theta\mathbin{\Vert} \sigma_{v3}\}\),\allowbreak{} \(\{C_{2\perp}\mathbin{\Vert} \sigma_{v3}\}\)\(\bigr\}\)}{
  \MOOJointRow{\{E\mathbin{\Vert} E\}}{(n_{x},\sqrt{3} n_{x},n_{z})}{0}{0}{(\frac{P_{2}}{\sqrt{3}},P_{2},P_{1})}{(0,0,0)}
  \MOOJointRow{\{E\mathbin{\Vert} C_{3}^{+}\}}{(-2 n_{x},0,n_{z})}{0}{0}{(\frac{-2 P_{2}}{\sqrt{3}},0,P_{1})}{(0,0,0)}
  \MOOJointRow{\{E\mathbin{\Vert} C_{3}^{-}\}}{(n_{x},-\sqrt{3} n_{x},n_{z})}{0}{0}{(\frac{P_{2}}{\sqrt{3}},-P_{2},P_{1})}{(0,0,0)}
  \MOOJointRow{\{E\mathbin{\Vert} C_{2z}\}}{(-n_{x},-\sqrt{3} n_{x},n_{z})}{0}{0}{(-\frac{P_{2}}{\sqrt{3}},-P_{2},P_{1})}{(0,0,0)}
  \MOOJointRow{\{E\mathbin{\Vert} C_{6}^{-}\}}{(2 n_{x},0,n_{z})}{0}{0}{(\frac{2 P_{2}}{\sqrt{3}},0,P_{1})}{(0,0,0)}
  \MOOJointRow{\{E\mathbin{\Vert} C_{6}^{+}\}}{(-n_{x},\sqrt{3} n_{x},n_{z})}{0}{0}{(-\frac{P_{2}}{\sqrt{3}},P_{2},P_{1})}{(0,0,0)}
  \MOOJointRow{\{E\mathbin{\Vert} \sigma_{v3}\}}{(-n_{x},-\sqrt{3} n_{x},-n_{z})}{0}{0}{(\frac{P_{2}}{\sqrt{3}},P_{2},P_{1})}{(0,0,0)}
  \MOOJointRow{\{E\mathbin{\Vert} \sigma_{y}\}}{(-n_{x},\sqrt{3} n_{x},-n_{z})}{0}{0}{(\frac{P_{2}}{\sqrt{3}},-P_{2},P_{1})}{(0,0,0)}
  \MOOJointRow{\{E\mathbin{\Vert} \sigma_{v2}\}}{(2 n_{x},0,-n_{z})}{0}{0}{(\frac{-2 P_{2}}{\sqrt{3}},0,P_{1})}{(0,0,0)}
  \MOOJointRow{\{E\mathbin{\Vert} \sigma_{d3}\}}{(n_{x},\sqrt{3} n_{x},-n_{z})}{0}{0}{(-\frac{P_{2}}{\sqrt{3}},-P_{2},P_{1})}{(0,0,0)}
  \MOOJointRow{\{E\mathbin{\Vert} \sigma_{x}\}}{(n_{x},-\sqrt{3} n_{x},-n_{z})}{0}{0}{(-\frac{P_{2}}{\sqrt{3}},P_{2},P_{1})}{(0,0,0)}
  \MOOJointRow{\{E\mathbin{\Vert} \sigma_{d2}\}}{(-2 n_{x},0,-n_{z})}{0}{0}{(\frac{2 P_{2}}{\sqrt{3}},0,P_{1})}{(0,0,0)}
}
\MOOJointClass{12}{f}{\(G_{f}=\bigl\{\)\(\{E\mathbin{\Vert} E\}\),\allowbreak{} \(\{\Theta\mathbin{\Vert} E\}\),\allowbreak{} \(\{C_{2\perp}\Theta\mathbin{\Vert} \sigma_{d3}\}\),\allowbreak{} \(\{C_{2\perp}\mathbin{\Vert} \sigma_{d3}\}\)\(\bigr\}\)}{
  \MOOJointRow{\{E\mathbin{\Vert} E\}}{(\sqrt{3} n_{x},-n_{x},n_{z})}{0}{0}{(-\sqrt{3} P_{2},P_{2},P_{1})}{(0,0,0)}
  \MOOJointRow{\{E\mathbin{\Vert} C_{3}^{+}\}}{(0,2 n_{x},n_{z})}{0}{0}{(0,-2 P_{2},P_{1})}{(0,0,0)}
  \MOOJointRow{\{E\mathbin{\Vert} C_{3}^{-}\}}{(-\sqrt{3} n_{x},-n_{x},n_{z})}{0}{0}{(\sqrt{3} P_{2},P_{2},P_{1})}{(0,0,0)}
  \MOOJointRow{\{E\mathbin{\Vert} C_{2z}\}}{(-\sqrt{3} n_{x},n_{x},n_{z})}{0}{0}{(\sqrt{3} P_{2},-P_{2},P_{1})}{(0,0,0)}
  \MOOJointRow{\{E\mathbin{\Vert} C_{6}^{-}\}}{(0,-2 n_{x},n_{z})}{0}{0}{(0,2 P_{2},P_{1})}{(0,0,0)}
  \MOOJointRow{\{E\mathbin{\Vert} C_{6}^{+}\}}{(\sqrt{3} n_{x},n_{x},n_{z})}{0}{0}{(-\sqrt{3} P_{2},-P_{2},P_{1})}{(0,0,0)}
  \MOOJointRow{\{E\mathbin{\Vert} \sigma_{v3}\}}{(\sqrt{3} n_{x},-n_{x},-n_{z})}{0}{0}{(\sqrt{3} P_{2},-P_{2},P_{1})}{(0,0,0)}
  \MOOJointRow{\{E\mathbin{\Vert} \sigma_{y}\}}{(-\sqrt{3} n_{x},-n_{x},-n_{z})}{0}{0}{(-\sqrt{3} P_{2},-P_{2},P_{1})}{(0,0,0)}
  \MOOJointRow{\{E\mathbin{\Vert} \sigma_{v2}\}}{(0,2 n_{x},-n_{z})}{0}{0}{(0,2 P_{2},P_{1})}{(0,0,0)}
  \MOOJointRow{\{E\mathbin{\Vert} \sigma_{d3}\}}{(-\sqrt{3} n_{x},n_{x},-n_{z})}{0}{0}{(-\sqrt{3} P_{2},P_{2},P_{1})}{(0,0,0)}
  \MOOJointRow{\{E\mathbin{\Vert} \sigma_{x}\}}{(\sqrt{3} n_{x},n_{x},-n_{z})}{0}{0}{(\sqrt{3} P_{2},P_{2},P_{1})}{(0,0,0)}
  \MOOJointRow{\{E\mathbin{\Vert} \sigma_{d2}\}}{(0,-2 n_{x},-n_{z})}{0}{0}{(0,-2 P_{2},P_{1})}{(0,0,0)}
}
\MOOJointClass{24}{g}{\(G_{g}=\bigl\{\)\(\{E\mathbin{\Vert} E\}\),\allowbreak{} \(\{\Theta\mathbin{\Vert} E\}\)\(\bigr\}\)}{
  \MOOJointRow{\{E\mathbin{\Vert} E\}}{(n_{x},n_{y},n_{z})}{A}{0}{(P_{3},P_{2},P_{1})}{(0,0,0)}
  \MOOJointRow{\{E\mathbin{\Vert} C_{3}^{+}\}}{(\frac{-n_{x}-\sqrt{3} n_{y}}{2},\frac{\sqrt{3} n_{x}-n_{y}}{2},n_{z})}{A}{0}{(\frac{-\sqrt{3} P_{2}-P_{3}}{2},\frac{-P_{2}+\sqrt{3} P_{3}}{2},P_{1})}{(0,0,0)}
  \MOOJointRow{\{E\mathbin{\Vert} C_{3}^{-}\}}{(\frac{-n_{x}+\sqrt{3} n_{y}}{2},\frac{-\sqrt{3} n_{x}-n_{y}}{2},n_{z})}{A}{0}{(\frac{\sqrt{3} P_{2}-P_{3}}{2},\frac{-P_{2}-\sqrt{3} P_{3}}{2},P_{1})}{(0,0,0)}
  \MOOJointRow{\{E\mathbin{\Vert} C_{2z}\}}{(-n_{x},-n_{y},n_{z})}{A}{0}{(-P_{3},-P_{2},P_{1})}{(0,0,0)}
  \MOOJointRow{\{E\mathbin{\Vert} C_{6}^{-}\}}{(\frac{n_{x}+\sqrt{3} n_{y}}{2},\frac{-\sqrt{3} n_{x}+n_{y}}{2},n_{z})}{A}{0}{(\frac{\sqrt{3} P_{2}+P_{3}}{2},\frac{P_{2}-\sqrt{3} P_{3}}{2},P_{1})}{(0,0,0)}
  \MOOJointRow{\{E\mathbin{\Vert} C_{6}^{+}\}}{(\frac{n_{x}-\sqrt{3} n_{y}}{2},\frac{\sqrt{3} n_{x}+n_{y}}{2},n_{z})}{A}{0}{(\frac{-\sqrt{3} P_{2}+P_{3}}{2},\frac{P_{2}+\sqrt{3} P_{3}}{2},P_{1})}{(0,0,0)}
  \MOOJointRow{\{E\mathbin{\Vert} \sigma_{v3}\}}{(\frac{n_{x}-\sqrt{3} n_{y}}{2},\frac{-\sqrt{3} n_{x}-n_{y}}{2},-n_{z})}{-A}{0}{(\frac{\sqrt{3} P_{2}-P_{3}}{2},\frac{P_{2}+\sqrt{3} P_{3}}{2},P_{1})}{(0,0,0)}
  \MOOJointRow{\{E\mathbin{\Vert} \sigma_{y}\}}{(-n_{x},n_{y},-n_{z})}{-A}{0}{(P_{3},-P_{2},P_{1})}{(0,0,0)}
  \MOOJointRow{\{E\mathbin{\Vert} \sigma_{v2}\}}{(\frac{n_{x}+\sqrt{3} n_{y}}{2},\frac{\sqrt{3} n_{x}-n_{y}}{2},-n_{z})}{-A}{0}{(\frac{-\sqrt{3} P_{2}-P_{3}}{2},\frac{P_{2}-\sqrt{3} P_{3}}{2},P_{1})}{(0,0,0)}
  \MOOJointRow{\{E\mathbin{\Vert} \sigma_{d3}\}}{(\frac{-n_{x}+\sqrt{3} n_{y}}{2},\frac{\sqrt{3} n_{x}+n_{y}}{2},-n_{z})}{-A}{0}{(\frac{-\sqrt{3} P_{2}+P_{3}}{2},\frac{-P_{2}-\sqrt{3} P_{3}}{2},P_{1})}{(0,0,0)}
  \MOOJointRow{\{E\mathbin{\Vert} \sigma_{x}\}}{(n_{x},-n_{y},-n_{z})}{-A}{0}{(-P_{3},P_{2},P_{1})}{(0,0,0)}
  \MOOJointRow{\{E\mathbin{\Vert} \sigma_{d2}\}}{(\frac{-n_{x}-\sqrt{3} n_{y}}{2},\frac{-\sqrt{3} n_{x}+n_{y}}{2},-n_{z})}{-A}{0}{(\frac{\sqrt{3} P_{2}+P_{3}}{2},\frac{-P_{2}+\sqrt{3} P_{3}}{2},P_{1})}{(0,0,0)}
  \MOOJointRow{\{C_{2\perp}\Theta\mathbin{\Vert} E\}}{(-n_{x},-n_{y},-n_{z})}{A}{0}{(P_{3},P_{2},P_{1})}{(0,0,0)}
  \MOOJointRow{\{C_{2\perp}\Theta\mathbin{\Vert} C_{3}^{+}\}}{(\frac{n_{x}+\sqrt{3} n_{y}}{2},\frac{-\sqrt{3} n_{x}+n_{y}}{2},-n_{z})}{A}{0}{(\frac{-\sqrt{3} P_{2}-P_{3}}{2},\frac{-P_{2}+\sqrt{3} P_{3}}{2},P_{1})}{(0,0,0)}
  \MOOJointRow{\{C_{2\perp}\Theta\mathbin{\Vert} C_{3}^{-}\}}{(\frac{n_{x}-\sqrt{3} n_{y}}{2},\frac{\sqrt{3} n_{x}+n_{y}}{2},-n_{z})}{A}{0}{(\frac{\sqrt{3} P_{2}-P_{3}}{2},\frac{-P_{2}-\sqrt{3} P_{3}}{2},P_{1})}{(0,0,0)}
  \MOOJointRow{\{C_{2\perp}\Theta\mathbin{\Vert} C_{2z}\}}{(n_{x},n_{y},-n_{z})}{A}{0}{(-P_{3},-P_{2},P_{1})}{(0,0,0)}
  \MOOJointRow{\{C_{2\perp}\Theta\mathbin{\Vert} C_{6}^{-}\}}{(\frac{-n_{x}-\sqrt{3} n_{y}}{2},\frac{\sqrt{3} n_{x}-n_{y}}{2},-n_{z})}{A}{0}{(\frac{\sqrt{3} P_{2}+P_{3}}{2},\frac{P_{2}-\sqrt{3} P_{3}}{2},P_{1})}{(0,0,0)}
  \MOOJointRow{\{C_{2\perp}\Theta\mathbin{\Vert} C_{6}^{+}\}}{(\frac{-n_{x}+\sqrt{3} n_{y}}{2},\frac{-\sqrt{3} n_{x}-n_{y}}{2},-n_{z})}{A}{0}{(\frac{-\sqrt{3} P_{2}+P_{3}}{2},\frac{P_{2}+\sqrt{3} P_{3}}{2},P_{1})}{(0,0,0)}
  \MOOJointRow{\{C_{2\perp}\Theta\mathbin{\Vert} \sigma_{v3}\}}{(\frac{-n_{x}+\sqrt{3} n_{y}}{2},\frac{\sqrt{3} n_{x}+n_{y}}{2},n_{z})}{-A}{0}{(\frac{\sqrt{3} P_{2}-P_{3}}{2},\frac{P_{2}+\sqrt{3} P_{3}}{2},P_{1})}{(0,0,0)}
  \MOOJointRow{\{C_{2\perp}\Theta\mathbin{\Vert} \sigma_{y}\}}{(n_{x},-n_{y},n_{z})}{-A}{0}{(P_{3},-P_{2},P_{1})}{(0,0,0)}
  \MOOJointRow{\{C_{2\perp}\Theta\mathbin{\Vert} \sigma_{v2}\}}{(\frac{-n_{x}-\sqrt{3} n_{y}}{2},\frac{-\sqrt{3} n_{x}+n_{y}}{2},n_{z})}{-A}{0}{(\frac{-\sqrt{3} P_{2}-P_{3}}{2},\frac{P_{2}-\sqrt{3} P_{3}}{2},P_{1})}{(0,0,0)}
  \MOOJointRow{\{C_{2\perp}\Theta\mathbin{\Vert} \sigma_{d3}\}}{(\frac{n_{x}-\sqrt{3} n_{y}}{2},\frac{-\sqrt{3} n_{x}-n_{y}}{2},n_{z})}{-A}{0}{(\frac{-\sqrt{3} P_{2}+P_{3}}{2},\frac{-P_{2}-\sqrt{3} P_{3}}{2},P_{1})}{(0,0,0)}
  \MOOJointRow{\{C_{2\perp}\Theta\mathbin{\Vert} \sigma_{x}\}}{(-n_{x},n_{y},n_{z})}{-A}{0}{(-P_{3},P_{2},P_{1})}{(0,0,0)}
  \MOOJointRow{\{C_{2\perp}\Theta\mathbin{\Vert} \sigma_{d2}\}}{(\frac{n_{x}+\sqrt{3} n_{y}}{2},\frac{\sqrt{3} n_{x}-n_{y}}{2},n_{z})}{-A}{0}{(\frac{\sqrt{3} P_{2}+P_{3}}{2},\frac{-P_{2}+\sqrt{3} P_{3}}{2},P_{1})}{(0,0,0)}
}
\MOOJointEndTable

\MOOJointTable{Wyckoff MOOs and tensorial forms for \mbox{\texttt{187.1.1.1.L}}, \mbox{\texttt{188.1.1.1.L}}}{tab:magnetic-orientation-140,tab:moo-responses-140}
\MOOJointClass{2}{a}{\(G_{a}=\bigl\{\)\(\{E\mathbin{\Vert} E\}\),\allowbreak{} \(\{E\mathbin{\Vert} C_{3}^{+}\}\),\allowbreak{} \(\{E\mathbin{\Vert} C_{3}^{-}\}\),\allowbreak{} \(\{E\mathbin{\Vert} \sigma_{z}\}\),\allowbreak{} \(\{E\mathbin{\Vert} S_{3}^{+}\}\),\allowbreak{} \(\{E\mathbin{\Vert} S_{3}^{-}\}\),\allowbreak{} \(\{C_{2\perp}\Theta\mathbin{\Vert} \sigma_{v3}\}\),\allowbreak{} \(\{C_{2\perp}\Theta\mathbin{\Vert} \sigma_{y}\}\),\allowbreak{} \(\{C_{2\perp}\Theta\mathbin{\Vert} \sigma_{v2}\}\),\allowbreak{} \(\{C_{2\perp}\Theta\mathbin{\Vert} C_{23}^{'}\}\),\allowbreak{} \(\{C_{2\perp}\Theta\mathbin{\Vert} C_{2x}\}\),\allowbreak{} \(\{C_{2\perp}\Theta\mathbin{\Vert} C_{22}^{'}\}\)\(\bigr\}\)}{
  \MOOJointRow{\{E\mathbin{\Vert} E\}}{(0,0,1)}{0}{0}{(0,0,0)}{(0,0,M_{1})}
  \MOOJointRow{\{E\mathbin{\Vert} \sigma_{v3}\}}{(0,0,-1)}{0}{0}{(0,0,0)}{(0,0,-M_{1})}
}
\MOOJointClass{6}{b}{\(G_{b}=\bigl\{\)\(\{E\mathbin{\Vert} E\}\),\allowbreak{} \(\{E\mathbin{\Vert} C_{23}^{'}\}\),\allowbreak{} \(\{C_{2\perp}\Theta\mathbin{\Vert} \sigma_{z}\}\),\allowbreak{} \(\{C_{2\perp}\Theta\mathbin{\Vert} \sigma_{v3}\}\)\(\bigr\}\)}{
  \MOOJointRow{\{E\mathbin{\Vert} E\}}{(1,\sqrt{3},0)}{0}{B}{(\frac{P_{1}}{\sqrt{3}},P_{1},0)}{(\frac{M_{1}}{\sqrt{3}},M_{1},0)}
  \MOOJointRow{\{E\mathbin{\Vert} C_{3}^{+}\}}{(-2,0,0)}{0}{B}{(\frac{-2 P_{1}}{\sqrt{3}},0,0)}{(\frac{-2 M_{1}}{\sqrt{3}},0,0)}
  \MOOJointRow{\{E\mathbin{\Vert} C_{3}^{-}\}}{(1,-\sqrt{3},0)}{0}{B}{(\frac{P_{1}}{\sqrt{3}},-P_{1},0)}{(\frac{M_{1}}{\sqrt{3}},-M_{1},0)}
  \MOOJointRow{\{E\mathbin{\Vert} \sigma_{z}\}}{(-1,-\sqrt{3},0)}{0}{-B}{(\frac{P_{1}}{\sqrt{3}},P_{1},0)}{(-\frac{M_{1}}{\sqrt{3}},-M_{1},0)}
  \MOOJointRow{\{E\mathbin{\Vert} S_{3}^{+}\}}{(2,0,0)}{0}{-B}{(\frac{-2 P_{1}}{\sqrt{3}},0,0)}{(\frac{2 M_{1}}{\sqrt{3}},0,0)}
  \MOOJointRow{\{E\mathbin{\Vert} S_{3}^{-}\}}{(-1,\sqrt{3},0)}{0}{-B}{(\frac{P_{1}}{\sqrt{3}},-P_{1},0)}{(-\frac{M_{1}}{\sqrt{3}},M_{1},0)}
}
\MOOJointClass{6}{c}{\(G_{c}=\bigl\{\)\(\{E\mathbin{\Vert} E\}\),\allowbreak{} \(\{E\mathbin{\Vert} \sigma_{v3}\}\),\allowbreak{} \(\{C_{2\perp}\Theta\mathbin{\Vert} \sigma_{z}\}\),\allowbreak{} \(\{C_{2\perp}\Theta\mathbin{\Vert} C_{23}^{'}\}\)\(\bigr\}\)}{
  \MOOJointRow{\{E\mathbin{\Vert} E\}}{(\sqrt{3},-1,0)}{0}{0}{(\frac{P_{1}}{\sqrt{3}},P_{1},0)}{(-\sqrt{3} M_{1},M_{1},0)}
  \MOOJointRow{\{E\mathbin{\Vert} C_{3}^{+}\}}{(0,2,0)}{0}{0}{(\frac{-2 P_{1}}{\sqrt{3}},0,0)}{(0,-2 M_{1},0)}
  \MOOJointRow{\{E\mathbin{\Vert} C_{3}^{-}\}}{(-\sqrt{3},-1,0)}{0}{0}{(\frac{P_{1}}{\sqrt{3}},-P_{1},0)}{(\sqrt{3} M_{1},M_{1},0)}
  \MOOJointRow{\{E\mathbin{\Vert} \sigma_{z}\}}{(-\sqrt{3},1,0)}{0}{0}{(\frac{P_{1}}{\sqrt{3}},P_{1},0)}{(\sqrt{3} M_{1},-M_{1},0)}
  \MOOJointRow{\{E\mathbin{\Vert} S_{3}^{+}\}}{(0,-2,0)}{0}{0}{(\frac{-2 P_{1}}{\sqrt{3}},0,0)}{(0,2 M_{1},0)}
  \MOOJointRow{\{E\mathbin{\Vert} S_{3}^{-}\}}{(\sqrt{3},1,0)}{0}{0}{(\frac{P_{1}}{\sqrt{3}},-P_{1},0)}{(-\sqrt{3} M_{1},-M_{1},0)}
}
\MOOJointClass{12}{d}{\(G_{d}=\bigl\{\)\(\{E\mathbin{\Vert} E\}\),\allowbreak{} \(\{C_{2\perp}\Theta\mathbin{\Vert} C_{23}^{'}\}\)\(\bigr\}\)}{
  \MOOJointRow{\{E\mathbin{\Vert} E\}}{(\sqrt{3} n_{x},-n_{x},n_{z})}{A}{0}{(\frac{P_{1}}{\sqrt{3}},P_{1},0)}{(-\sqrt{3} M_{2},M_{2},M_{1})}
  \MOOJointRow{\{E\mathbin{\Vert} C_{3}^{+}\}}{(0,2 n_{x},n_{z})}{A}{0}{(\frac{-2 P_{1}}{\sqrt{3}},0,0)}{(0,-2 M_{2},M_{1})}
  \MOOJointRow{\{E\mathbin{\Vert} C_{3}^{-}\}}{(-\sqrt{3} n_{x},-n_{x},n_{z})}{A}{0}{(\frac{P_{1}}{\sqrt{3}},-P_{1},0)}{(\sqrt{3} M_{2},M_{2},M_{1})}
  \MOOJointRow{\{E\mathbin{\Vert} \sigma_{z}\}}{(-\sqrt{3} n_{x},n_{x},n_{z})}{-A}{0}{(\frac{P_{1}}{\sqrt{3}},P_{1},0)}{(\sqrt{3} M_{2},-M_{2},M_{1})}
  \MOOJointRow{\{E\mathbin{\Vert} S_{3}^{+}\}}{(0,-2 n_{x},n_{z})}{-A}{0}{(\frac{-2 P_{1}}{\sqrt{3}},0,0)}{(0,2 M_{2},M_{1})}
  \MOOJointRow{\{E\mathbin{\Vert} S_{3}^{-}\}}{(\sqrt{3} n_{x},n_{x},n_{z})}{-A}{0}{(\frac{P_{1}}{\sqrt{3}},-P_{1},0)}{(-\sqrt{3} M_{2},-M_{2},M_{1})}
  \MOOJointRow{\{E\mathbin{\Vert} \sigma_{v3}\}}{(\sqrt{3} n_{x},-n_{x},-n_{z})}{-A}{0}{(\frac{P_{1}}{\sqrt{3}},P_{1},0)}{(-\sqrt{3} M_{2},M_{2},-M_{1})}
  \MOOJointRow{\{E\mathbin{\Vert} \sigma_{y}\}}{(-\sqrt{3} n_{x},-n_{x},-n_{z})}{-A}{0}{(\frac{P_{1}}{\sqrt{3}},-P_{1},0)}{(\sqrt{3} M_{2},M_{2},-M_{1})}
  \MOOJointRow{\{E\mathbin{\Vert} \sigma_{v2}\}}{(0,2 n_{x},-n_{z})}{-A}{0}{(\frac{-2 P_{1}}{\sqrt{3}},0,0)}{(0,-2 M_{2},-M_{1})}
  \MOOJointRow{\{E\mathbin{\Vert} C_{23}^{'}\}}{(-\sqrt{3} n_{x},n_{x},-n_{z})}{A}{0}{(\frac{P_{1}}{\sqrt{3}},P_{1},0)}{(\sqrt{3} M_{2},-M_{2},-M_{1})}
  \MOOJointRow{\{E\mathbin{\Vert} C_{2x}\}}{(\sqrt{3} n_{x},n_{x},-n_{z})}{A}{0}{(\frac{P_{1}}{\sqrt{3}},-P_{1},0)}{(-\sqrt{3} M_{2},-M_{2},-M_{1})}
  \MOOJointRow{\{E\mathbin{\Vert} C_{22}^{'}\}}{(0,-2 n_{x},-n_{z})}{A}{0}{(\frac{-2 P_{1}}{\sqrt{3}},0,0)}{(0,2 M_{2},-M_{1})}
}
\MOOJointClass{12}{e}{\(G_{e}=\bigl\{\)\(\{E\mathbin{\Vert} E\}\),\allowbreak{} \(\{C_{2\perp}\Theta\mathbin{\Vert} \sigma_{z}\}\)\(\bigr\}\)}{
  \MOOJointRow{\{E\mathbin{\Vert} E\}}{(n_{x},n_{y},0)}{0}{B}{(P_{2},P_{1},0)}{(M_{2},M_{1},0)}
  \MOOJointRow{\{E\mathbin{\Vert} C_{3}^{+}\}}{(\frac{-n_{x}-\sqrt{3} n_{y}}{2},\frac{\sqrt{3} n_{x}-n_{y}}{2},0)}{0}{B}{(\frac{-\sqrt{3} P_{1}-P_{2}}{2},\frac{-P_{1}+\sqrt{3} P_{2}}{2},0)}{(\frac{-\sqrt{3} M_{1}-M_{2}}{2},\frac{-M_{1}+\sqrt{3} M_{2}}{2},0)}
  \MOOJointRow{\{E\mathbin{\Vert} C_{3}^{-}\}}{(\frac{-n_{x}+\sqrt{3} n_{y}}{2},\frac{-\sqrt{3} n_{x}-n_{y}}{2},0)}{0}{B}{(\frac{\sqrt{3} P_{1}-P_{2}}{2},\frac{-P_{1}-\sqrt{3} P_{2}}{2},0)}{(\frac{\sqrt{3} M_{1}-M_{2}}{2},\frac{-M_{1}-\sqrt{3} M_{2}}{2},0)}
  \MOOJointRow{\{E\mathbin{\Vert} \sigma_{z}\}}{(-n_{x},-n_{y},0)}{0}{-B}{(P_{2},P_{1},0)}{(-M_{2},-M_{1},0)}
  \MOOJointRow{\{E\mathbin{\Vert} S_{3}^{+}\}}{(\frac{n_{x}+\sqrt{3} n_{y}}{2},\frac{-\sqrt{3} n_{x}+n_{y}}{2},0)}{0}{-B}{(\frac{-\sqrt{3} P_{1}-P_{2}}{2},\frac{-P_{1}+\sqrt{3} P_{2}}{2},0)}{(\frac{\sqrt{3} M_{1}+M_{2}}{2},\frac{M_{1}-\sqrt{3} M_{2}}{2},0)}
  \MOOJointRow{\{E\mathbin{\Vert} S_{3}^{-}\}}{(\frac{n_{x}-\sqrt{3} n_{y}}{2},\frac{\sqrt{3} n_{x}+n_{y}}{2},0)}{0}{-B}{(\frac{\sqrt{3} P_{1}-P_{2}}{2},\frac{-P_{1}-\sqrt{3} P_{2}}{2},0)}{(\frac{-\sqrt{3} M_{1}+M_{2}}{2},\frac{M_{1}+\sqrt{3} M_{2}}{2},0)}
  \MOOJointRow{\{E\mathbin{\Vert} \sigma_{v3}\}}{(\frac{n_{x}-\sqrt{3} n_{y}}{2},\frac{-\sqrt{3} n_{x}-n_{y}}{2},0)}{0}{-B}{(\frac{\sqrt{3} P_{1}-P_{2}}{2},\frac{P_{1}+\sqrt{3} P_{2}}{2},0)}{(\frac{-\sqrt{3} M_{1}+M_{2}}{2},\frac{-M_{1}-\sqrt{3} M_{2}}{2},0)}
  \MOOJointRow{\{E\mathbin{\Vert} \sigma_{y}\}}{(-n_{x},n_{y},0)}{0}{-B}{(P_{2},-P_{1},0)}{(-M_{2},M_{1},0)}
  \MOOJointRow{\{E\mathbin{\Vert} \sigma_{v2}\}}{(\frac{n_{x}+\sqrt{3} n_{y}}{2},\frac{\sqrt{3} n_{x}-n_{y}}{2},0)}{0}{-B}{(\frac{-\sqrt{3} P_{1}-P_{2}}{2},\frac{P_{1}-\sqrt{3} P_{2}}{2},0)}{(\frac{\sqrt{3} M_{1}+M_{2}}{2},\frac{-M_{1}+\sqrt{3} M_{2}}{2},0)}
  \MOOJointRow{\{E\mathbin{\Vert} C_{23}^{'}\}}{(\frac{-n_{x}+\sqrt{3} n_{y}}{2},\frac{\sqrt{3} n_{x}+n_{y}}{2},0)}{0}{B}{(\frac{\sqrt{3} P_{1}-P_{2}}{2},\frac{P_{1}+\sqrt{3} P_{2}}{2},0)}{(\frac{\sqrt{3} M_{1}-M_{2}}{2},\frac{M_{1}+\sqrt{3} M_{2}}{2},0)}
  \MOOJointRow{\{E\mathbin{\Vert} C_{2x}\}}{(n_{x},-n_{y},0)}{0}{B}{(P_{2},-P_{1},0)}{(M_{2},-M_{1},0)}
  \MOOJointRow{\{E\mathbin{\Vert} C_{22}^{'}\}}{(\frac{-n_{x}-\sqrt{3} n_{y}}{2},\frac{-\sqrt{3} n_{x}+n_{y}}{2},0)}{0}{B}{(\frac{-\sqrt{3} P_{1}-P_{2}}{2},\frac{P_{1}-\sqrt{3} P_{2}}{2},0)}{(\frac{-\sqrt{3} M_{1}-M_{2}}{2},\frac{M_{1}-\sqrt{3} M_{2}}{2},0)}
}
\MOOJointClass{12}{f}{\(G_{f}=\bigl\{\)\(\{E\mathbin{\Vert} E\}\),\allowbreak{} \(\{C_{2\perp}\Theta\mathbin{\Vert} \sigma_{v3}\}\)\(\bigr\}\)}{
  \MOOJointRow{\{E\mathbin{\Vert} E\}}{(n_{x},\sqrt{3} n_{x},n_{z})}{0}{B}{(\frac{P_{2}}{\sqrt{3}},P_{2},P_{1})}{(\frac{M_{2}}{\sqrt{3}},M_{2},M_{1})}
  \MOOJointRow{\{E\mathbin{\Vert} C_{3}^{+}\}}{(-2 n_{x},0,n_{z})}{0}{B}{(\frac{-2 P_{2}}{\sqrt{3}},0,P_{1})}{(\frac{-2 M_{2}}{\sqrt{3}},0,M_{1})}
  \MOOJointRow{\{E\mathbin{\Vert} C_{3}^{-}\}}{(n_{x},-\sqrt{3} n_{x},n_{z})}{0}{B}{(\frac{P_{2}}{\sqrt{3}},-P_{2},P_{1})}{(\frac{M_{2}}{\sqrt{3}},-M_{2},M_{1})}
  \MOOJointRow{\{E\mathbin{\Vert} \sigma_{z}\}}{(-n_{x},-\sqrt{3} n_{x},n_{z})}{0}{-B}{(\frac{P_{2}}{\sqrt{3}},P_{2},-P_{1})}{(-\frac{M_{2}}{\sqrt{3}},-M_{2},M_{1})}
  \MOOJointRow{\{E\mathbin{\Vert} S_{3}^{+}\}}{(2 n_{x},0,n_{z})}{0}{-B}{(\frac{-2 P_{2}}{\sqrt{3}},0,-P_{1})}{(\frac{2 M_{2}}{\sqrt{3}},0,M_{1})}
  \MOOJointRow{\{E\mathbin{\Vert} S_{3}^{-}\}}{(-n_{x},\sqrt{3} n_{x},n_{z})}{0}{-B}{(\frac{P_{2}}{\sqrt{3}},-P_{2},-P_{1})}{(-\frac{M_{2}}{\sqrt{3}},M_{2},M_{1})}
  \MOOJointRow{\{E\mathbin{\Vert} \sigma_{v3}\}}{(-n_{x},-\sqrt{3} n_{x},-n_{z})}{0}{-B}{(\frac{P_{2}}{\sqrt{3}},P_{2},P_{1})}{(-\frac{M_{2}}{\sqrt{3}},-M_{2},-M_{1})}
  \MOOJointRow{\{E\mathbin{\Vert} \sigma_{y}\}}{(-n_{x},\sqrt{3} n_{x},-n_{z})}{0}{-B}{(\frac{P_{2}}{\sqrt{3}},-P_{2},P_{1})}{(-\frac{M_{2}}{\sqrt{3}},M_{2},-M_{1})}
  \MOOJointRow{\{E\mathbin{\Vert} \sigma_{v2}\}}{(2 n_{x},0,-n_{z})}{0}{-B}{(\frac{-2 P_{2}}{\sqrt{3}},0,P_{1})}{(\frac{2 M_{2}}{\sqrt{3}},0,-M_{1})}
  \MOOJointRow{\{E\mathbin{\Vert} C_{23}^{'}\}}{(n_{x},\sqrt{3} n_{x},-n_{z})}{0}{B}{(\frac{P_{2}}{\sqrt{3}},P_{2},-P_{1})}{(\frac{M_{2}}{\sqrt{3}},M_{2},-M_{1})}
  \MOOJointRow{\{E\mathbin{\Vert} C_{2x}\}}{(n_{x},-\sqrt{3} n_{x},-n_{z})}{0}{B}{(\frac{P_{2}}{\sqrt{3}},-P_{2},-P_{1})}{(\frac{M_{2}}{\sqrt{3}},-M_{2},-M_{1})}
  \MOOJointRow{\{E\mathbin{\Vert} C_{22}^{'}\}}{(-2 n_{x},0,-n_{z})}{0}{B}{(\frac{-2 P_{2}}{\sqrt{3}},0,-P_{1})}{(\frac{-2 M_{2}}{\sqrt{3}},0,-M_{1})}
}
\MOOJointClass{24}{g}{\(G_{g}=\bigl\{\)\(\{E\mathbin{\Vert} E\}\)\(\bigr\}\)}{
  \MOOJointRow{\{E\mathbin{\Vert} E\}}{(n_{x},n_{y},n_{z})}{A}{B}{(P_{3},P_{2},P_{1})}{(M_{3},M_{2},M_{1})}
  \MOOJointRow{\{E\mathbin{\Vert} C_{3}^{+}\}}{(\frac{-n_{x}-\sqrt{3} n_{y}}{2},\frac{\sqrt{3} n_{x}-n_{y}}{2},n_{z})}{A}{B}{(\frac{-\sqrt{3} P_{2}-P_{3}}{2},\frac{-P_{2}+\sqrt{3} P_{3}}{2},P_{1})}{(\frac{-\sqrt{3} M_{2}-M_{3}}{2},\frac{-M_{2}+\sqrt{3} M_{3}}{2},M_{1})}
  \MOOJointRow{\{E\mathbin{\Vert} C_{3}^{-}\}}{(\frac{-n_{x}+\sqrt{3} n_{y}}{2},\frac{-\sqrt{3} n_{x}-n_{y}}{2},n_{z})}{A}{B}{(\frac{\sqrt{3} P_{2}-P_{3}}{2},\frac{-P_{2}-\sqrt{3} P_{3}}{2},P_{1})}{(\frac{\sqrt{3} M_{2}-M_{3}}{2},\frac{-M_{2}-\sqrt{3} M_{3}}{2},M_{1})}
  \MOOJointRow{\{E\mathbin{\Vert} \sigma_{z}\}}{(-n_{x},-n_{y},n_{z})}{-A}{-B}{(P_{3},P_{2},-P_{1})}{(-M_{3},-M_{2},M_{1})}
  \MOOJointRow{\{E\mathbin{\Vert} S_{3}^{+}\}}{(\frac{n_{x}+\sqrt{3} n_{y}}{2},\frac{-\sqrt{3} n_{x}+n_{y}}{2},n_{z})}{-A}{-B}{(\frac{-\sqrt{3} P_{2}-P_{3}}{2},\frac{-P_{2}+\sqrt{3} P_{3}}{2},-P_{1})}{(\frac{\sqrt{3} M_{2}+M_{3}}{2},\frac{M_{2}-\sqrt{3} M_{3}}{2},M_{1})}
  \MOOJointRow{\{E\mathbin{\Vert} S_{3}^{-}\}}{(\frac{n_{x}-\sqrt{3} n_{y}}{2},\frac{\sqrt{3} n_{x}+n_{y}}{2},n_{z})}{-A}{-B}{(\frac{\sqrt{3} P_{2}-P_{3}}{2},\frac{-P_{2}-\sqrt{3} P_{3}}{2},-P_{1})}{(\frac{-\sqrt{3} M_{2}+M_{3}}{2},\frac{M_{2}+\sqrt{3} M_{3}}{2},M_{1})}
  \MOOJointRow{\{E\mathbin{\Vert} \sigma_{v3}\}}{(\frac{n_{x}-\sqrt{3} n_{y}}{2},\frac{-\sqrt{3} n_{x}-n_{y}}{2},-n_{z})}{-A}{-B}{(\frac{\sqrt{3} P_{2}-P_{3}}{2},\frac{P_{2}+\sqrt{3} P_{3}}{2},P_{1})}{(\frac{-\sqrt{3} M_{2}+M_{3}}{2},\frac{-M_{2}-\sqrt{3} M_{3}}{2},-M_{1})}
  \MOOJointRow{\{E\mathbin{\Vert} \sigma_{y}\}}{(-n_{x},n_{y},-n_{z})}{-A}{-B}{(P_{3},-P_{2},P_{1})}{(-M_{3},M_{2},-M_{1})}
  \MOOJointRow{\{E\mathbin{\Vert} \sigma_{v2}\}}{(\frac{n_{x}+\sqrt{3} n_{y}}{2},\frac{\sqrt{3} n_{x}-n_{y}}{2},-n_{z})}{-A}{-B}{(\frac{-\sqrt{3} P_{2}-P_{3}}{2},\frac{P_{2}-\sqrt{3} P_{3}}{2},P_{1})}{(\frac{\sqrt{3} M_{2}+M_{3}}{2},\frac{-M_{2}+\sqrt{3} M_{3}}{2},-M_{1})}
  \MOOJointRow{\{E\mathbin{\Vert} C_{23}^{'}\}}{(\frac{-n_{x}+\sqrt{3} n_{y}}{2},\frac{\sqrt{3} n_{x}+n_{y}}{2},-n_{z})}{A}{B}{(\frac{\sqrt{3} P_{2}-P_{3}}{2},\frac{P_{2}+\sqrt{3} P_{3}}{2},-P_{1})}{(\frac{\sqrt{3} M_{2}-M_{3}}{2},\frac{M_{2}+\sqrt{3} M_{3}}{2},-M_{1})}
  \MOOJointRow{\{E\mathbin{\Vert} C_{2x}\}}{(n_{x},-n_{y},-n_{z})}{A}{B}{(P_{3},-P_{2},-P_{1})}{(M_{3},-M_{2},-M_{1})}
  \MOOJointRow{\{E\mathbin{\Vert} C_{22}^{'}\}}{(\frac{-n_{x}-\sqrt{3} n_{y}}{2},\frac{-\sqrt{3} n_{x}+n_{y}}{2},-n_{z})}{A}{B}{(\frac{-\sqrt{3} P_{2}-P_{3}}{2},\frac{P_{2}-\sqrt{3} P_{3}}{2},-P_{1})}{(\frac{-\sqrt{3} M_{2}-M_{3}}{2},\frac{M_{2}-\sqrt{3} M_{3}}{2},-M_{1})}
  \MOOJointRow{\{C_{2\perp}\Theta\mathbin{\Vert} E\}}{(-n_{x},-n_{y},-n_{z})}{A}{-B}{(P_{3},P_{2},P_{1})}{(-M_{3},-M_{2},-M_{1})}
  \MOOJointRow{\{C_{2\perp}\Theta\mathbin{\Vert} C_{3}^{+}\}}{(\frac{n_{x}+\sqrt{3} n_{y}}{2},\frac{-\sqrt{3} n_{x}+n_{y}}{2},-n_{z})}{A}{-B}{(\frac{-\sqrt{3} P_{2}-P_{3}}{2},\frac{-P_{2}+\sqrt{3} P_{3}}{2},P_{1})}{(\frac{\sqrt{3} M_{2}+M_{3}}{2},\frac{M_{2}-\sqrt{3} M_{3}}{2},-M_{1})}
  \MOOJointRow{\{C_{2\perp}\Theta\mathbin{\Vert} C_{3}^{-}\}}{(\frac{n_{x}-\sqrt{3} n_{y}}{2},\frac{\sqrt{3} n_{x}+n_{y}}{2},-n_{z})}{A}{-B}{(\frac{\sqrt{3} P_{2}-P_{3}}{2},\frac{-P_{2}-\sqrt{3} P_{3}}{2},P_{1})}{(\frac{-\sqrt{3} M_{2}+M_{3}}{2},\frac{M_{2}+\sqrt{3} M_{3}}{2},-M_{1})}
  \MOOJointRow{\{C_{2\perp}\Theta\mathbin{\Vert} \sigma_{z}\}}{(n_{x},n_{y},-n_{z})}{-A}{B}{(P_{3},P_{2},-P_{1})}{(M_{3},M_{2},-M_{1})}
  \MOOJointRow{\{C_{2\perp}\Theta\mathbin{\Vert} S_{3}^{+}\}}{(\frac{-n_{x}-\sqrt{3} n_{y}}{2},\frac{\sqrt{3} n_{x}-n_{y}}{2},-n_{z})}{-A}{B}{(\frac{-\sqrt{3} P_{2}-P_{3}}{2},\frac{-P_{2}+\sqrt{3} P_{3}}{2},-P_{1})}{(\frac{-\sqrt{3} M_{2}-M_{3}}{2},\frac{-M_{2}+\sqrt{3} M_{3}}{2},-M_{1})}
  \MOOJointRow{\{C_{2\perp}\Theta\mathbin{\Vert} S_{3}^{-}\}}{(\frac{-n_{x}+\sqrt{3} n_{y}}{2},\frac{-\sqrt{3} n_{x}-n_{y}}{2},-n_{z})}{-A}{B}{(\frac{\sqrt{3} P_{2}-P_{3}}{2},\frac{-P_{2}-\sqrt{3} P_{3}}{2},-P_{1})}{(\frac{\sqrt{3} M_{2}-M_{3}}{2},\frac{-M_{2}-\sqrt{3} M_{3}}{2},-M_{1})}
  \MOOJointRow{\{C_{2\perp}\Theta\mathbin{\Vert} \sigma_{v3}\}}{(\frac{-n_{x}+\sqrt{3} n_{y}}{2},\frac{\sqrt{3} n_{x}+n_{y}}{2},n_{z})}{-A}{B}{(\frac{\sqrt{3} P_{2}-P_{3}}{2},\frac{P_{2}+\sqrt{3} P_{3}}{2},P_{1})}{(\frac{\sqrt{3} M_{2}-M_{3}}{2},\frac{M_{2}+\sqrt{3} M_{3}}{2},M_{1})}
  \MOOJointRow{\{C_{2\perp}\Theta\mathbin{\Vert} \sigma_{y}\}}{(n_{x},-n_{y},n_{z})}{-A}{B}{(P_{3},-P_{2},P_{1})}{(M_{3},-M_{2},M_{1})}
  \MOOJointRow{\{C_{2\perp}\Theta\mathbin{\Vert} \sigma_{v2}\}}{(\frac{-n_{x}-\sqrt{3} n_{y}}{2},\frac{-\sqrt{3} n_{x}+n_{y}}{2},n_{z})}{-A}{B}{(\frac{-\sqrt{3} P_{2}-P_{3}}{2},\frac{P_{2}-\sqrt{3} P_{3}}{2},P_{1})}{(\frac{-\sqrt{3} M_{2}-M_{3}}{2},\frac{M_{2}-\sqrt{3} M_{3}}{2},M_{1})}
  \MOOJointRow{\{C_{2\perp}\Theta\mathbin{\Vert} C_{23}^{'}\}}{(\frac{n_{x}-\sqrt{3} n_{y}}{2},\frac{-\sqrt{3} n_{x}-n_{y}}{2},n_{z})}{A}{-B}{(\frac{\sqrt{3} P_{2}-P_{3}}{2},\frac{P_{2}+\sqrt{3} P_{3}}{2},-P_{1})}{(\frac{-\sqrt{3} M_{2}+M_{3}}{2},\frac{-M_{2}-\sqrt{3} M_{3}}{2},M_{1})}
  \MOOJointRow{\{C_{2\perp}\Theta\mathbin{\Vert} C_{2x}\}}{(-n_{x},n_{y},n_{z})}{A}{-B}{(P_{3},-P_{2},-P_{1})}{(-M_{3},M_{2},M_{1})}
  \MOOJointRow{\{C_{2\perp}\Theta\mathbin{\Vert} C_{22}^{'}\}}{(\frac{n_{x}+\sqrt{3} n_{y}}{2},\frac{\sqrt{3} n_{x}-n_{y}}{2},n_{z})}{A}{-B}{(\frac{-\sqrt{3} P_{2}-P_{3}}{2},\frac{P_{2}-\sqrt{3} P_{3}}{2},-P_{1})}{(\frac{\sqrt{3} M_{2}+M_{3}}{2},\frac{-M_{2}+\sqrt{3} M_{3}}{2},M_{1})}
}
\MOOJointEndTable

\MOOJointTable{Wyckoff MOOs and tensorial forms for \mbox{\texttt{187.1.2.1.L}}, \mbox{\texttt{188.1.2.1.L}}}{tab:magnetic-orientation-141,tab:moo-responses-141}
\MOOJointClass{2}{a}{\(G_{a}=\bigl\{\)\(\{E\mathbin{\Vert} E\}\),\allowbreak{} \(\{E\mathbin{\Vert} C_{3}^{+}\}\),\allowbreak{} \(\{E\mathbin{\Vert} C_{3}^{-}\}\),\allowbreak{} \(\{E\mathbin{\Vert} \sigma_{z}\}\),\allowbreak{} \(\{E\mathbin{\Vert} S_{3}^{+}\}\),\allowbreak{} \(\{E\mathbin{\Vert} S_{3}^{-}\}\),\allowbreak{} \(\{C_{2\perp}\mathbin{\Vert} \sigma_{v3}\}\),\allowbreak{} \(\{C_{2\perp}\mathbin{\Vert} \sigma_{y}\}\),\allowbreak{} \(\{C_{2\perp}\mathbin{\Vert} \sigma_{v2}\}\),\allowbreak{} \(\{C_{2\perp}\mathbin{\Vert} C_{23}^{'}\}\),\allowbreak{} \(\{C_{2\perp}\mathbin{\Vert} C_{2x}\}\),\allowbreak{} \(\{C_{2\perp}\mathbin{\Vert} C_{22}^{'}\}\)\(\bigr\}\)}{
  \MOOJointRow{\{E\mathbin{\Vert} E\}}{(0,0,1)}{0}{0}{(0,0,0)}{(0,0,0)}
  \MOOJointRow{\{\Theta\mathbin{\Vert} \sigma_{v3}\}}{(0,0,-1)}{0}{0}{(0,0,0)}{(0,0,0)}
}
\MOOJointClass{6}{b}{\(G_{b}=\bigl\{\)\(\{E\mathbin{\Vert} E\}\),\allowbreak{} \(\{\Theta\mathbin{\Vert} C_{23}^{'}\}\),\allowbreak{} \(\{C_{2\perp}\Theta\mathbin{\Vert} \sigma_{z}\}\),\allowbreak{} \(\{C_{2\perp}\mathbin{\Vert} \sigma_{v3}\}\)\(\bigr\}\)}{
  \MOOJointRow{\{E\mathbin{\Vert} E\}}{(1,\sqrt{3},0)}{0}{0}{(\frac{P_{1}}{\sqrt{3}},P_{1},0)}{(-\sqrt{3} M_{1},M_{1},0)}
  \MOOJointRow{\{E\mathbin{\Vert} C_{3}^{+}\}}{(-2,0,0)}{0}{0}{(\frac{-2 P_{1}}{\sqrt{3}},0,0)}{(0,-2 M_{1},0)}
  \MOOJointRow{\{E\mathbin{\Vert} C_{3}^{-}\}}{(1,-\sqrt{3},0)}{0}{0}{(\frac{P_{1}}{\sqrt{3}},-P_{1},0)}{(\sqrt{3} M_{1},M_{1},0)}
  \MOOJointRow{\{E\mathbin{\Vert} \sigma_{z}\}}{(-1,-\sqrt{3},0)}{0}{0}{(\frac{P_{1}}{\sqrt{3}},P_{1},0)}{(\sqrt{3} M_{1},-M_{1},0)}
  \MOOJointRow{\{E\mathbin{\Vert} S_{3}^{+}\}}{(2,0,0)}{0}{0}{(\frac{-2 P_{1}}{\sqrt{3}},0,0)}{(0,2 M_{1},0)}
  \MOOJointRow{\{E\mathbin{\Vert} S_{3}^{-}\}}{(-1,\sqrt{3},0)}{0}{0}{(\frac{P_{1}}{\sqrt{3}},-P_{1},0)}{(-\sqrt{3} M_{1},-M_{1},0)}
}
\MOOJointClass{6}{c}{\(G_{c}=\bigl\{\)\(\{E\mathbin{\Vert} E\}\),\allowbreak{} \(\{\Theta\mathbin{\Vert} \sigma_{v3}\}\),\allowbreak{} \(\{C_{2\perp}\Theta\mathbin{\Vert} \sigma_{z}\}\),\allowbreak{} \(\{C_{2\perp}\mathbin{\Vert} C_{23}^{'}\}\)\(\bigr\}\)}{
  \MOOJointRow{\{E\mathbin{\Vert} E\}}{(\sqrt{3},-1,0)}{0}{B}{(\frac{P_{1}}{\sqrt{3}},P_{1},0)}{(\frac{M_{1}}{\sqrt{3}},M_{1},0)}
  \MOOJointRow{\{E\mathbin{\Vert} C_{3}^{+}\}}{(0,2,0)}{0}{B}{(\frac{-2 P_{1}}{\sqrt{3}},0,0)}{(\frac{-2 M_{1}}{\sqrt{3}},0,0)}
  \MOOJointRow{\{E\mathbin{\Vert} C_{3}^{-}\}}{(-\sqrt{3},-1,0)}{0}{B}{(\frac{P_{1}}{\sqrt{3}},-P_{1},0)}{(\frac{M_{1}}{\sqrt{3}},-M_{1},0)}
  \MOOJointRow{\{E\mathbin{\Vert} \sigma_{z}\}}{(-\sqrt{3},1,0)}{0}{-B}{(\frac{P_{1}}{\sqrt{3}},P_{1},0)}{(-\frac{M_{1}}{\sqrt{3}},-M_{1},0)}
  \MOOJointRow{\{E\mathbin{\Vert} S_{3}^{+}\}}{(0,-2,0)}{0}{-B}{(\frac{-2 P_{1}}{\sqrt{3}},0,0)}{(\frac{2 M_{1}}{\sqrt{3}},0,0)}
  \MOOJointRow{\{E\mathbin{\Vert} S_{3}^{-}\}}{(\sqrt{3},1,0)}{0}{-B}{(\frac{P_{1}}{\sqrt{3}},-P_{1},0)}{(-\frac{M_{1}}{\sqrt{3}},M_{1},0)}
}
\MOOJointClass{12}{d}{\(G_{d}=\bigl\{\)\(\{E\mathbin{\Vert} E\}\),\allowbreak{} \(\{C_{2\perp}\mathbin{\Vert} C_{23}^{'}\}\)\(\bigr\}\)}{
  \MOOJointRow{\{E\mathbin{\Vert} E\}}{(\sqrt{3} n_{x},-n_{x},n_{z})}{A}{B}{(\frac{P_{1}}{\sqrt{3}},P_{1},0)}{(\frac{M_{1}}{\sqrt{3}},M_{1},0)}
  \MOOJointRow{\{E\mathbin{\Vert} C_{3}^{+}\}}{(0,2 n_{x},n_{z})}{A}{B}{(\frac{-2 P_{1}}{\sqrt{3}},0,0)}{(\frac{-2 M_{1}}{\sqrt{3}},0,0)}
  \MOOJointRow{\{E\mathbin{\Vert} C_{3}^{-}\}}{(-\sqrt{3} n_{x},-n_{x},n_{z})}{A}{B}{(\frac{P_{1}}{\sqrt{3}},-P_{1},0)}{(\frac{M_{1}}{\sqrt{3}},-M_{1},0)}
  \MOOJointRow{\{E\mathbin{\Vert} \sigma_{z}\}}{(-\sqrt{3} n_{x},n_{x},n_{z})}{-A}{-B}{(\frac{P_{1}}{\sqrt{3}},P_{1},0)}{(-\frac{M_{1}}{\sqrt{3}},-M_{1},0)}
  \MOOJointRow{\{E\mathbin{\Vert} S_{3}^{+}\}}{(0,-2 n_{x},n_{z})}{-A}{-B}{(\frac{-2 P_{1}}{\sqrt{3}},0,0)}{(\frac{2 M_{1}}{\sqrt{3}},0,0)}
  \MOOJointRow{\{E\mathbin{\Vert} S_{3}^{-}\}}{(\sqrt{3} n_{x},n_{x},n_{z})}{-A}{-B}{(\frac{P_{1}}{\sqrt{3}},-P_{1},0)}{(-\frac{M_{1}}{\sqrt{3}},M_{1},0)}
  \MOOJointRow{\{\Theta\mathbin{\Vert} \sigma_{v3}\}}{(\sqrt{3} n_{x},-n_{x},-n_{z})}{-A}{B}{(\frac{P_{1}}{\sqrt{3}},P_{1},0)}{(\frac{M_{1}}{\sqrt{3}},M_{1},0)}
  \MOOJointRow{\{\Theta\mathbin{\Vert} \sigma_{y}\}}{(-\sqrt{3} n_{x},-n_{x},-n_{z})}{-A}{B}{(\frac{P_{1}}{\sqrt{3}},-P_{1},0)}{(\frac{M_{1}}{\sqrt{3}},-M_{1},0)}
  \MOOJointRow{\{\Theta\mathbin{\Vert} \sigma_{v2}\}}{(0,2 n_{x},-n_{z})}{-A}{B}{(\frac{-2 P_{1}}{\sqrt{3}},0,0)}{(\frac{-2 M_{1}}{\sqrt{3}},0,0)}
  \MOOJointRow{\{\Theta\mathbin{\Vert} C_{23}^{'}\}}{(-\sqrt{3} n_{x},n_{x},-n_{z})}{A}{-B}{(\frac{P_{1}}{\sqrt{3}},P_{1},0)}{(-\frac{M_{1}}{\sqrt{3}},-M_{1},0)}
  \MOOJointRow{\{\Theta\mathbin{\Vert} C_{2x}\}}{(\sqrt{3} n_{x},n_{x},-n_{z})}{A}{-B}{(\frac{P_{1}}{\sqrt{3}},-P_{1},0)}{(-\frac{M_{1}}{\sqrt{3}},M_{1},0)}
  \MOOJointRow{\{\Theta\mathbin{\Vert} C_{22}^{'}\}}{(0,-2 n_{x},-n_{z})}{A}{-B}{(\frac{-2 P_{1}}{\sqrt{3}},0,0)}{(\frac{2 M_{1}}{\sqrt{3}},0,0)}
}
\MOOJointClass{12}{e}{\(G_{e}=\bigl\{\)\(\{E\mathbin{\Vert} E\}\),\allowbreak{} \(\{C_{2\perp}\Theta\mathbin{\Vert} \sigma_{z}\}\)\(\bigr\}\)}{
  \MOOJointRow{\{E\mathbin{\Vert} E\}}{(n_{x},n_{y},0)}{0}{B}{(P_{2},P_{1},0)}{(M_{2},M_{1},0)}
  \MOOJointRow{\{E\mathbin{\Vert} C_{3}^{+}\}}{(\frac{-n_{x}-\sqrt{3} n_{y}}{2},\frac{\sqrt{3} n_{x}-n_{y}}{2},0)}{0}{B}{(\frac{-\sqrt{3} P_{1}-P_{2}}{2},\frac{-P_{1}+\sqrt{3} P_{2}}{2},0)}{(\frac{-\sqrt{3} M_{1}-M_{2}}{2},\frac{-M_{1}+\sqrt{3} M_{2}}{2},0)}
  \MOOJointRow{\{E\mathbin{\Vert} C_{3}^{-}\}}{(\frac{-n_{x}+\sqrt{3} n_{y}}{2},\frac{-\sqrt{3} n_{x}-n_{y}}{2},0)}{0}{B}{(\frac{\sqrt{3} P_{1}-P_{2}}{2},\frac{-P_{1}-\sqrt{3} P_{2}}{2},0)}{(\frac{\sqrt{3} M_{1}-M_{2}}{2},\frac{-M_{1}-\sqrt{3} M_{2}}{2},0)}
  \MOOJointRow{\{E\mathbin{\Vert} \sigma_{z}\}}{(-n_{x},-n_{y},0)}{0}{-B}{(P_{2},P_{1},0)}{(-M_{2},-M_{1},0)}
  \MOOJointRow{\{E\mathbin{\Vert} S_{3}^{+}\}}{(\frac{n_{x}+\sqrt{3} n_{y}}{2},\frac{-\sqrt{3} n_{x}+n_{y}}{2},0)}{0}{-B}{(\frac{-\sqrt{3} P_{1}-P_{2}}{2},\frac{-P_{1}+\sqrt{3} P_{2}}{2},0)}{(\frac{\sqrt{3} M_{1}+M_{2}}{2},\frac{M_{1}-\sqrt{3} M_{2}}{2},0)}
  \MOOJointRow{\{E\mathbin{\Vert} S_{3}^{-}\}}{(\frac{n_{x}-\sqrt{3} n_{y}}{2},\frac{\sqrt{3} n_{x}+n_{y}}{2},0)}{0}{-B}{(\frac{\sqrt{3} P_{1}-P_{2}}{2},\frac{-P_{1}-\sqrt{3} P_{2}}{2},0)}{(\frac{-\sqrt{3} M_{1}+M_{2}}{2},\frac{M_{1}+\sqrt{3} M_{2}}{2},0)}
  \MOOJointRow{\{\Theta\mathbin{\Vert} \sigma_{v3}\}}{(\frac{n_{x}-\sqrt{3} n_{y}}{2},\frac{-\sqrt{3} n_{x}-n_{y}}{2},0)}{0}{B}{(\frac{\sqrt{3} P_{1}-P_{2}}{2},\frac{P_{1}+\sqrt{3} P_{2}}{2},0)}{(\frac{\sqrt{3} M_{1}-M_{2}}{2},\frac{M_{1}+\sqrt{3} M_{2}}{2},0)}
  \MOOJointRow{\{\Theta\mathbin{\Vert} \sigma_{y}\}}{(-n_{x},n_{y},0)}{0}{B}{(P_{2},-P_{1},0)}{(M_{2},-M_{1},0)}
  \MOOJointRow{\{\Theta\mathbin{\Vert} \sigma_{v2}\}}{(\frac{n_{x}+\sqrt{3} n_{y}}{2},\frac{\sqrt{3} n_{x}-n_{y}}{2},0)}{0}{B}{(\frac{-\sqrt{3} P_{1}-P_{2}}{2},\frac{P_{1}-\sqrt{3} P_{2}}{2},0)}{(\frac{-\sqrt{3} M_{1}-M_{2}}{2},\frac{M_{1}-\sqrt{3} M_{2}}{2},0)}
  \MOOJointRow{\{\Theta\mathbin{\Vert} C_{23}^{'}\}}{(\frac{-n_{x}+\sqrt{3} n_{y}}{2},\frac{\sqrt{3} n_{x}+n_{y}}{2},0)}{0}{-B}{(\frac{\sqrt{3} P_{1}-P_{2}}{2},\frac{P_{1}+\sqrt{3} P_{2}}{2},0)}{(\frac{-\sqrt{3} M_{1}+M_{2}}{2},\frac{-M_{1}-\sqrt{3} M_{2}}{2},0)}
  \MOOJointRow{\{\Theta\mathbin{\Vert} C_{2x}\}}{(n_{x},-n_{y},0)}{0}{-B}{(P_{2},-P_{1},0)}{(-M_{2},M_{1},0)}
  \MOOJointRow{\{\Theta\mathbin{\Vert} C_{22}^{'}\}}{(\frac{-n_{x}-\sqrt{3} n_{y}}{2},\frac{-\sqrt{3} n_{x}+n_{y}}{2},0)}{0}{-B}{(\frac{-\sqrt{3} P_{1}-P_{2}}{2},\frac{P_{1}-\sqrt{3} P_{2}}{2},0)}{(\frac{\sqrt{3} M_{1}+M_{2}}{2},\frac{-M_{1}+\sqrt{3} M_{2}}{2},0)}
}
\MOOJointClass{12}{f}{\(G_{f}=\bigl\{\)\(\{E\mathbin{\Vert} E\}\),\allowbreak{} \(\{C_{2\perp}\mathbin{\Vert} \sigma_{v3}\}\)\(\bigr\}\)}{
  \MOOJointRow{\{E\mathbin{\Vert} E\}}{(n_{x},\sqrt{3} n_{x},n_{z})}{0}{0}{(\frac{P_{2}}{\sqrt{3}},P_{2},P_{1})}{(-\sqrt{3} M_{1},M_{1},0)}
  \MOOJointRow{\{E\mathbin{\Vert} C_{3}^{+}\}}{(-2 n_{x},0,n_{z})}{0}{0}{(\frac{-2 P_{2}}{\sqrt{3}},0,P_{1})}{(0,-2 M_{1},0)}
  \MOOJointRow{\{E\mathbin{\Vert} C_{3}^{-}\}}{(n_{x},-\sqrt{3} n_{x},n_{z})}{0}{0}{(\frac{P_{2}}{\sqrt{3}},-P_{2},P_{1})}{(\sqrt{3} M_{1},M_{1},0)}
  \MOOJointRow{\{E\mathbin{\Vert} \sigma_{z}\}}{(-n_{x},-\sqrt{3} n_{x},n_{z})}{0}{0}{(\frac{P_{2}}{\sqrt{3}},P_{2},-P_{1})}{(\sqrt{3} M_{1},-M_{1},0)}
  \MOOJointRow{\{E\mathbin{\Vert} S_{3}^{+}\}}{(2 n_{x},0,n_{z})}{0}{0}{(\frac{-2 P_{2}}{\sqrt{3}},0,-P_{1})}{(0,2 M_{1},0)}
  \MOOJointRow{\{E\mathbin{\Vert} S_{3}^{-}\}}{(-n_{x},\sqrt{3} n_{x},n_{z})}{0}{0}{(\frac{P_{2}}{\sqrt{3}},-P_{2},-P_{1})}{(-\sqrt{3} M_{1},-M_{1},0)}
  \MOOJointRow{\{\Theta\mathbin{\Vert} \sigma_{v3}\}}{(-n_{x},-\sqrt{3} n_{x},-n_{z})}{0}{0}{(\frac{P_{2}}{\sqrt{3}},P_{2},P_{1})}{(\sqrt{3} M_{1},-M_{1},0)}
  \MOOJointRow{\{\Theta\mathbin{\Vert} \sigma_{y}\}}{(-n_{x},\sqrt{3} n_{x},-n_{z})}{0}{0}{(\frac{P_{2}}{\sqrt{3}},-P_{2},P_{1})}{(-\sqrt{3} M_{1},-M_{1},0)}
  \MOOJointRow{\{\Theta\mathbin{\Vert} \sigma_{v2}\}}{(2 n_{x},0,-n_{z})}{0}{0}{(\frac{-2 P_{2}}{\sqrt{3}},0,P_{1})}{(0,2 M_{1},0)}
  \MOOJointRow{\{\Theta\mathbin{\Vert} C_{23}^{'}\}}{(n_{x},\sqrt{3} n_{x},-n_{z})}{0}{0}{(\frac{P_{2}}{\sqrt{3}},P_{2},-P_{1})}{(-\sqrt{3} M_{1},M_{1},0)}
  \MOOJointRow{\{\Theta\mathbin{\Vert} C_{2x}\}}{(n_{x},-\sqrt{3} n_{x},-n_{z})}{0}{0}{(\frac{P_{2}}{\sqrt{3}},-P_{2},-P_{1})}{(\sqrt{3} M_{1},M_{1},0)}
  \MOOJointRow{\{\Theta\mathbin{\Vert} C_{22}^{'}\}}{(-2 n_{x},0,-n_{z})}{0}{0}{(\frac{-2 P_{2}}{\sqrt{3}},0,-P_{1})}{(0,-2 M_{1},0)}
}
\MOOJointClass{24}{g}{\(G_{g}=\bigl\{\)\(\{E\mathbin{\Vert} E\}\)\(\bigr\}\)}{
  \MOOJointRow{\{E\mathbin{\Vert} E\}}{(n_{x},n_{y},n_{z})}{A}{B}{(P_{3},P_{2},P_{1})}{(M_{3},M_{2},M_{1})}
  \MOOJointRow{\{E\mathbin{\Vert} C_{3}^{+}\}}{(\frac{-n_{x}-\sqrt{3} n_{y}}{2},\frac{\sqrt{3} n_{x}-n_{y}}{2},n_{z})}{A}{B}{(\frac{-\sqrt{3} P_{2}-P_{3}}{2},\frac{-P_{2}+\sqrt{3} P_{3}}{2},P_{1})}{(\frac{-\sqrt{3} M_{2}-M_{3}}{2},\frac{-M_{2}+\sqrt{3} M_{3}}{2},M_{1})}
  \MOOJointRow{\{E\mathbin{\Vert} C_{3}^{-}\}}{(\frac{-n_{x}+\sqrt{3} n_{y}}{2},\frac{-\sqrt{3} n_{x}-n_{y}}{2},n_{z})}{A}{B}{(\frac{\sqrt{3} P_{2}-P_{3}}{2},\frac{-P_{2}-\sqrt{3} P_{3}}{2},P_{1})}{(\frac{\sqrt{3} M_{2}-M_{3}}{2},\frac{-M_{2}-\sqrt{3} M_{3}}{2},M_{1})}
  \MOOJointRow{\{E\mathbin{\Vert} \sigma_{z}\}}{(-n_{x},-n_{y},n_{z})}{-A}{-B}{(P_{3},P_{2},-P_{1})}{(-M_{3},-M_{2},M_{1})}
  \MOOJointRow{\{E\mathbin{\Vert} S_{3}^{+}\}}{(\frac{n_{x}+\sqrt{3} n_{y}}{2},\frac{-\sqrt{3} n_{x}+n_{y}}{2},n_{z})}{-A}{-B}{(\frac{-\sqrt{3} P_{2}-P_{3}}{2},\frac{-P_{2}+\sqrt{3} P_{3}}{2},-P_{1})}{(\frac{\sqrt{3} M_{2}+M_{3}}{2},\frac{M_{2}-\sqrt{3} M_{3}}{2},M_{1})}
  \MOOJointRow{\{E\mathbin{\Vert} S_{3}^{-}\}}{(\frac{n_{x}-\sqrt{3} n_{y}}{2},\frac{\sqrt{3} n_{x}+n_{y}}{2},n_{z})}{-A}{-B}{(\frac{\sqrt{3} P_{2}-P_{3}}{2},\frac{-P_{2}-\sqrt{3} P_{3}}{2},-P_{1})}{(\frac{-\sqrt{3} M_{2}+M_{3}}{2},\frac{M_{2}+\sqrt{3} M_{3}}{2},M_{1})}
  \MOOJointRow{\{\Theta\mathbin{\Vert} \sigma_{v3}\}}{(\frac{n_{x}-\sqrt{3} n_{y}}{2},\frac{-\sqrt{3} n_{x}-n_{y}}{2},-n_{z})}{-A}{B}{(\frac{\sqrt{3} P_{2}-P_{3}}{2},\frac{P_{2}+\sqrt{3} P_{3}}{2},P_{1})}{(\frac{\sqrt{3} M_{2}-M_{3}}{2},\frac{M_{2}+\sqrt{3} M_{3}}{2},M_{1})}
  \MOOJointRow{\{\Theta\mathbin{\Vert} \sigma_{y}\}}{(-n_{x},n_{y},-n_{z})}{-A}{B}{(P_{3},-P_{2},P_{1})}{(M_{3},-M_{2},M_{1})}
  \MOOJointRow{\{\Theta\mathbin{\Vert} \sigma_{v2}\}}{(\frac{n_{x}+\sqrt{3} n_{y}}{2},\frac{\sqrt{3} n_{x}-n_{y}}{2},-n_{z})}{-A}{B}{(\frac{-\sqrt{3} P_{2}-P_{3}}{2},\frac{P_{2}-\sqrt{3} P_{3}}{2},P_{1})}{(\frac{-\sqrt{3} M_{2}-M_{3}}{2},\frac{M_{2}-\sqrt{3} M_{3}}{2},M_{1})}
  \MOOJointRow{\{\Theta\mathbin{\Vert} C_{23}^{'}\}}{(\frac{-n_{x}+\sqrt{3} n_{y}}{2},\frac{\sqrt{3} n_{x}+n_{y}}{2},-n_{z})}{A}{-B}{(\frac{\sqrt{3} P_{2}-P_{3}}{2},\frac{P_{2}+\sqrt{3} P_{3}}{2},-P_{1})}{(\frac{-\sqrt{3} M_{2}+M_{3}}{2},\frac{-M_{2}-\sqrt{3} M_{3}}{2},M_{1})}
  \MOOJointRow{\{\Theta\mathbin{\Vert} C_{2x}\}}{(n_{x},-n_{y},-n_{z})}{A}{-B}{(P_{3},-P_{2},-P_{1})}{(-M_{3},M_{2},M_{1})}
  \MOOJointRow{\{\Theta\mathbin{\Vert} C_{22}^{'}\}}{(\frac{-n_{x}-\sqrt{3} n_{y}}{2},\frac{-\sqrt{3} n_{x}+n_{y}}{2},-n_{z})}{A}{-B}{(\frac{-\sqrt{3} P_{2}-P_{3}}{2},\frac{P_{2}-\sqrt{3} P_{3}}{2},-P_{1})}{(\frac{\sqrt{3} M_{2}+M_{3}}{2},\frac{-M_{2}+\sqrt{3} M_{3}}{2},M_{1})}
  \MOOJointRow{\{C_{2\perp}\Theta\mathbin{\Vert} E\}}{(-n_{x},-n_{y},-n_{z})}{A}{-B}{(P_{3},P_{2},P_{1})}{(-M_{3},-M_{2},-M_{1})}
  \MOOJointRow{\{C_{2\perp}\Theta\mathbin{\Vert} C_{3}^{+}\}}{(\frac{n_{x}+\sqrt{3} n_{y}}{2},\frac{-\sqrt{3} n_{x}+n_{y}}{2},-n_{z})}{A}{-B}{(\frac{-\sqrt{3} P_{2}-P_{3}}{2},\frac{-P_{2}+\sqrt{3} P_{3}}{2},P_{1})}{(\frac{\sqrt{3} M_{2}+M_{3}}{2},\frac{M_{2}-\sqrt{3} M_{3}}{2},-M_{1})}
  \MOOJointRow{\{C_{2\perp}\Theta\mathbin{\Vert} C_{3}^{-}\}}{(\frac{n_{x}-\sqrt{3} n_{y}}{2},\frac{\sqrt{3} n_{x}+n_{y}}{2},-n_{z})}{A}{-B}{(\frac{\sqrt{3} P_{2}-P_{3}}{2},\frac{-P_{2}-\sqrt{3} P_{3}}{2},P_{1})}{(\frac{-\sqrt{3} M_{2}+M_{3}}{2},\frac{M_{2}+\sqrt{3} M_{3}}{2},-M_{1})}
  \MOOJointRow{\{C_{2\perp}\Theta\mathbin{\Vert} \sigma_{z}\}}{(n_{x},n_{y},-n_{z})}{-A}{B}{(P_{3},P_{2},-P_{1})}{(M_{3},M_{2},-M_{1})}
  \MOOJointRow{\{C_{2\perp}\Theta\mathbin{\Vert} S_{3}^{+}\}}{(\frac{-n_{x}-\sqrt{3} n_{y}}{2},\frac{\sqrt{3} n_{x}-n_{y}}{2},-n_{z})}{-A}{B}{(\frac{-\sqrt{3} P_{2}-P_{3}}{2},\frac{-P_{2}+\sqrt{3} P_{3}}{2},-P_{1})}{(\frac{-\sqrt{3} M_{2}-M_{3}}{2},\frac{-M_{2}+\sqrt{3} M_{3}}{2},-M_{1})}
  \MOOJointRow{\{C_{2\perp}\Theta\mathbin{\Vert} S_{3}^{-}\}}{(\frac{-n_{x}+\sqrt{3} n_{y}}{2},\frac{-\sqrt{3} n_{x}-n_{y}}{2},-n_{z})}{-A}{B}{(\frac{\sqrt{3} P_{2}-P_{3}}{2},\frac{-P_{2}-\sqrt{3} P_{3}}{2},-P_{1})}{(\frac{\sqrt{3} M_{2}-M_{3}}{2},\frac{-M_{2}-\sqrt{3} M_{3}}{2},-M_{1})}
  \MOOJointRow{\{C_{2\perp}\mathbin{\Vert} \sigma_{v3}\}}{(\frac{-n_{x}+\sqrt{3} n_{y}}{2},\frac{\sqrt{3} n_{x}+n_{y}}{2},n_{z})}{-A}{-B}{(\frac{\sqrt{3} P_{2}-P_{3}}{2},\frac{P_{2}+\sqrt{3} P_{3}}{2},P_{1})}{(\frac{-\sqrt{3} M_{2}+M_{3}}{2},\frac{-M_{2}-\sqrt{3} M_{3}}{2},-M_{1})}
  \MOOJointRow{\{C_{2\perp}\mathbin{\Vert} \sigma_{y}\}}{(n_{x},-n_{y},n_{z})}{-A}{-B}{(P_{3},-P_{2},P_{1})}{(-M_{3},M_{2},-M_{1})}
  \MOOJointRow{\{C_{2\perp}\mathbin{\Vert} \sigma_{v2}\}}{(\frac{-n_{x}-\sqrt{3} n_{y}}{2},\frac{-\sqrt{3} n_{x}+n_{y}}{2},n_{z})}{-A}{-B}{(\frac{-\sqrt{3} P_{2}-P_{3}}{2},\frac{P_{2}-\sqrt{3} P_{3}}{2},P_{1})}{(\frac{\sqrt{3} M_{2}+M_{3}}{2},\frac{-M_{2}+\sqrt{3} M_{3}}{2},-M_{1})}
  \MOOJointRow{\{C_{2\perp}\mathbin{\Vert} C_{23}^{'}\}}{(\frac{n_{x}-\sqrt{3} n_{y}}{2},\frac{-\sqrt{3} n_{x}-n_{y}}{2},n_{z})}{A}{B}{(\frac{\sqrt{3} P_{2}-P_{3}}{2},\frac{P_{2}+\sqrt{3} P_{3}}{2},-P_{1})}{(\frac{\sqrt{3} M_{2}-M_{3}}{2},\frac{M_{2}+\sqrt{3} M_{3}}{2},-M_{1})}
  \MOOJointRow{\{C_{2\perp}\mathbin{\Vert} C_{2x}\}}{(-n_{x},n_{y},n_{z})}{A}{B}{(P_{3},-P_{2},-P_{1})}{(M_{3},-M_{2},-M_{1})}
  \MOOJointRow{\{C_{2\perp}\mathbin{\Vert} C_{22}^{'}\}}{(\frac{n_{x}+\sqrt{3} n_{y}}{2},\frac{\sqrt{3} n_{x}-n_{y}}{2},n_{z})}{A}{B}{(\frac{-\sqrt{3} P_{2}-P_{3}}{2},\frac{P_{2}-\sqrt{3} P_{3}}{2},-P_{1})}{(\frac{-\sqrt{3} M_{2}-M_{3}}{2},\frac{M_{2}-\sqrt{3} M_{3}}{2},-M_{1})}
}
\MOOJointEndTable

\MOOJointTable{Wyckoff MOOs and tensorial forms for \mbox{\texttt{187.1.2.2.L}}, \mbox{\texttt{188.1.2.2.L}}}{tab:magnetic-orientation-142,tab:moo-responses-142}
\MOOJointClass{2}{a}{\(G_{a}=\bigl\{\)\(\{E\mathbin{\Vert} E\}\),\allowbreak{} \(\{E\mathbin{\Vert} C_{3}^{+}\}\),\allowbreak{} \(\{E\mathbin{\Vert} C_{3}^{-}\}\),\allowbreak{} \(\{\Theta\mathbin{\Vert} \sigma_{z}\}\),\allowbreak{} \(\{\Theta\mathbin{\Vert} S_{3}^{+}\}\),\allowbreak{} \(\{\Theta\mathbin{\Vert} S_{3}^{-}\}\),\allowbreak{} \(\{C_{2\perp}\Theta\mathbin{\Vert} \sigma_{v3}\}\),\allowbreak{} \(\{C_{2\perp}\Theta\mathbin{\Vert} \sigma_{y}\}\),\allowbreak{} \(\{C_{2\perp}\Theta\mathbin{\Vert} \sigma_{v2}\}\),\allowbreak{} \(\{C_{2\perp}\mathbin{\Vert} C_{23}^{'}\}\),\allowbreak{} \(\{C_{2\perp}\mathbin{\Vert} C_{2x}\}\),\allowbreak{} \(\{C_{2\perp}\mathbin{\Vert} C_{22}^{'}\}\)\(\bigr\}\)}{
  \MOOJointRow{\{E\mathbin{\Vert} E\}}{(0,0,1)}{0}{B}{(0,0,0)}{(0,0,0)}
  \MOOJointRow{\{E\mathbin{\Vert} \sigma_{v3}\}}{(0,0,-1)}{0}{-B}{(0,0,0)}{(0,0,0)}
}
\MOOJointClass{6}{b}{\(G_{b}=\bigl\{\)\(\{E\mathbin{\Vert} E\}\),\allowbreak{} \(\{\Theta\mathbin{\Vert} C_{23}^{'}\}\),\allowbreak{} \(\{C_{2\perp}\Theta\mathbin{\Vert} \sigma_{v3}\}\),\allowbreak{} \(\{C_{2\perp}\mathbin{\Vert} \sigma_{z}\}\)\(\bigr\}\)}{
  \MOOJointRow{\{E\mathbin{\Vert} E\}}{(1,\sqrt{3},0)}{0}{0}{(\frac{P_{1}}{\sqrt{3}},P_{1},0)}{(0,0,M_{1})}
  \MOOJointRow{\{E\mathbin{\Vert} C_{3}^{+}\}}{(-2,0,0)}{0}{0}{(\frac{-2 P_{1}}{\sqrt{3}},0,0)}{(0,0,M_{1})}
  \MOOJointRow{\{E\mathbin{\Vert} C_{3}^{-}\}}{(1,-\sqrt{3},0)}{0}{0}{(\frac{P_{1}}{\sqrt{3}},-P_{1},0)}{(0,0,M_{1})}
  \MOOJointRow{\{E\mathbin{\Vert} \sigma_{v3}\}}{(-1,-\sqrt{3},0)}{0}{0}{(\frac{P_{1}}{\sqrt{3}},P_{1},0)}{(0,0,-M_{1})}
  \MOOJointRow{\{E\mathbin{\Vert} \sigma_{y}\}}{(-1,\sqrt{3},0)}{0}{0}{(\frac{P_{1}}{\sqrt{3}},-P_{1},0)}{(0,0,-M_{1})}
  \MOOJointRow{\{E\mathbin{\Vert} \sigma_{v2}\}}{(2,0,0)}{0}{0}{(\frac{-2 P_{1}}{\sqrt{3}},0,0)}{(0,0,-M_{1})}
}
\MOOJointClass{6}{c}{\(G_{c}=\bigl\{\)\(\{E\mathbin{\Vert} E\}\),\allowbreak{} \(\{E\mathbin{\Vert} \sigma_{v3}\}\),\allowbreak{} \(\{C_{2\perp}\mathbin{\Vert} \sigma_{z}\}\),\allowbreak{} \(\{C_{2\perp}\mathbin{\Vert} C_{23}^{'}\}\)\(\bigr\}\)}{
  \MOOJointRow{\{E\mathbin{\Vert} E\}}{(\sqrt{3},-1,0)}{0}{0}{(\frac{P_{1}}{\sqrt{3}},P_{1},0)}{(0,0,0)}
  \MOOJointRow{\{E\mathbin{\Vert} C_{3}^{+}\}}{(0,2,0)}{0}{0}{(\frac{-2 P_{1}}{\sqrt{3}},0,0)}{(0,0,0)}
  \MOOJointRow{\{E\mathbin{\Vert} C_{3}^{-}\}}{(-\sqrt{3},-1,0)}{0}{0}{(\frac{P_{1}}{\sqrt{3}},-P_{1},0)}{(0,0,0)}
  \MOOJointRow{\{\Theta\mathbin{\Vert} \sigma_{z}\}}{(-\sqrt{3},1,0)}{0}{0}{(\frac{P_{1}}{\sqrt{3}},P_{1},0)}{(0,0,0)}
  \MOOJointRow{\{\Theta\mathbin{\Vert} S_{3}^{+}\}}{(0,-2,0)}{0}{0}{(\frac{-2 P_{1}}{\sqrt{3}},0,0)}{(0,0,0)}
  \MOOJointRow{\{\Theta\mathbin{\Vert} S_{3}^{-}\}}{(\sqrt{3},1,0)}{0}{0}{(\frac{P_{1}}{\sqrt{3}},-P_{1},0)}{(0,0,0)}
}
\MOOJointClass{12}{d}{\(G_{d}=\bigl\{\)\(\{E\mathbin{\Vert} E\}\),\allowbreak{} \(\{C_{2\perp}\mathbin{\Vert} C_{23}^{'}\}\)\(\bigr\}\)}{
  \MOOJointRow{\{E\mathbin{\Vert} E\}}{(\sqrt{3} n_{x},-n_{x},n_{z})}{A}{B}{(\frac{P_{1}}{\sqrt{3}},P_{1},0)}{(\frac{M_{1}}{\sqrt{3}},M_{1},0)}
  \MOOJointRow{\{E\mathbin{\Vert} C_{3}^{+}\}}{(0,2 n_{x},n_{z})}{A}{B}{(\frac{-2 P_{1}}{\sqrt{3}},0,0)}{(\frac{-2 M_{1}}{\sqrt{3}},0,0)}
  \MOOJointRow{\{E\mathbin{\Vert} C_{3}^{-}\}}{(-\sqrt{3} n_{x},-n_{x},n_{z})}{A}{B}{(\frac{P_{1}}{\sqrt{3}},-P_{1},0)}{(\frac{M_{1}}{\sqrt{3}},-M_{1},0)}
  \MOOJointRow{\{E\mathbin{\Vert} \sigma_{v3}\}}{(\sqrt{3} n_{x},-n_{x},-n_{z})}{-A}{-B}{(\frac{P_{1}}{\sqrt{3}},P_{1},0)}{(-\frac{M_{1}}{\sqrt{3}},-M_{1},0)}
  \MOOJointRow{\{E\mathbin{\Vert} \sigma_{y}\}}{(-\sqrt{3} n_{x},-n_{x},-n_{z})}{-A}{-B}{(\frac{P_{1}}{\sqrt{3}},-P_{1},0)}{(-\frac{M_{1}}{\sqrt{3}},M_{1},0)}
  \MOOJointRow{\{E\mathbin{\Vert} \sigma_{v2}\}}{(0,2 n_{x},-n_{z})}{-A}{-B}{(\frac{-2 P_{1}}{\sqrt{3}},0,0)}{(\frac{2 M_{1}}{\sqrt{3}},0,0)}
  \MOOJointRow{\{\Theta\mathbin{\Vert} \sigma_{z}\}}{(-\sqrt{3} n_{x},n_{x},n_{z})}{-A}{B}{(\frac{P_{1}}{\sqrt{3}},P_{1},0)}{(\frac{M_{1}}{\sqrt{3}},M_{1},0)}
  \MOOJointRow{\{\Theta\mathbin{\Vert} S_{3}^{+}\}}{(0,-2 n_{x},n_{z})}{-A}{B}{(\frac{-2 P_{1}}{\sqrt{3}},0,0)}{(\frac{-2 M_{1}}{\sqrt{3}},0,0)}
  \MOOJointRow{\{\Theta\mathbin{\Vert} S_{3}^{-}\}}{(\sqrt{3} n_{x},n_{x},n_{z})}{-A}{B}{(\frac{P_{1}}{\sqrt{3}},-P_{1},0)}{(\frac{M_{1}}{\sqrt{3}},-M_{1},0)}
  \MOOJointRow{\{\Theta\mathbin{\Vert} C_{23}^{'}\}}{(-\sqrt{3} n_{x},n_{x},-n_{z})}{A}{-B}{(\frac{P_{1}}{\sqrt{3}},P_{1},0)}{(-\frac{M_{1}}{\sqrt{3}},-M_{1},0)}
  \MOOJointRow{\{\Theta\mathbin{\Vert} C_{2x}\}}{(\sqrt{3} n_{x},n_{x},-n_{z})}{A}{-B}{(\frac{P_{1}}{\sqrt{3}},-P_{1},0)}{(-\frac{M_{1}}{\sqrt{3}},M_{1},0)}
  \MOOJointRow{\{\Theta\mathbin{\Vert} C_{22}^{'}\}}{(0,-2 n_{x},-n_{z})}{A}{-B}{(\frac{-2 P_{1}}{\sqrt{3}},0,0)}{(\frac{2 M_{1}}{\sqrt{3}},0,0)}
}
\MOOJointClass{12}{e}{\(G_{e}=\bigl\{\)\(\{E\mathbin{\Vert} E\}\),\allowbreak{} \(\{C_{2\perp}\mathbin{\Vert} \sigma_{z}\}\)\(\bigr\}\)}{
  \MOOJointRow{\{E\mathbin{\Vert} E\}}{(n_{x},n_{y},0)}{0}{0}{(P_{2},P_{1},0)}{(0,0,M_{1})}
  \MOOJointRow{\{E\mathbin{\Vert} C_{3}^{+}\}}{(\frac{-n_{x}-\sqrt{3} n_{y}}{2},\frac{\sqrt{3} n_{x}-n_{y}}{2},0)}{0}{0}{(\frac{-\sqrt{3} P_{1}-P_{2}}{2},\frac{-P_{1}+\sqrt{3} P_{2}}{2},0)}{(0,0,M_{1})}
  \MOOJointRow{\{E\mathbin{\Vert} C_{3}^{-}\}}{(\frac{-n_{x}+\sqrt{3} n_{y}}{2},\frac{-\sqrt{3} n_{x}-n_{y}}{2},0)}{0}{0}{(\frac{\sqrt{3} P_{1}-P_{2}}{2},\frac{-P_{1}-\sqrt{3} P_{2}}{2},0)}{(0,0,M_{1})}
  \MOOJointRow{\{E\mathbin{\Vert} \sigma_{v3}\}}{(\frac{n_{x}-\sqrt{3} n_{y}}{2},\frac{-\sqrt{3} n_{x}-n_{y}}{2},0)}{0}{0}{(\frac{\sqrt{3} P_{1}-P_{2}}{2},\frac{P_{1}+\sqrt{3} P_{2}}{2},0)}{(0,0,-M_{1})}
  \MOOJointRow{\{E\mathbin{\Vert} \sigma_{y}\}}{(-n_{x},n_{y},0)}{0}{0}{(P_{2},-P_{1},0)}{(0,0,-M_{1})}
  \MOOJointRow{\{E\mathbin{\Vert} \sigma_{v2}\}}{(\frac{n_{x}+\sqrt{3} n_{y}}{2},\frac{\sqrt{3} n_{x}-n_{y}}{2},0)}{0}{0}{(\frac{-\sqrt{3} P_{1}-P_{2}}{2},\frac{P_{1}-\sqrt{3} P_{2}}{2},0)}{(0,0,-M_{1})}
  \MOOJointRow{\{\Theta\mathbin{\Vert} \sigma_{z}\}}{(-n_{x},-n_{y},0)}{0}{0}{(P_{2},P_{1},0)}{(0,0,-M_{1})}
  \MOOJointRow{\{\Theta\mathbin{\Vert} S_{3}^{+}\}}{(\frac{n_{x}+\sqrt{3} n_{y}}{2},\frac{-\sqrt{3} n_{x}+n_{y}}{2},0)}{0}{0}{(\frac{-\sqrt{3} P_{1}-P_{2}}{2},\frac{-P_{1}+\sqrt{3} P_{2}}{2},0)}{(0,0,-M_{1})}
  \MOOJointRow{\{\Theta\mathbin{\Vert} S_{3}^{-}\}}{(\frac{n_{x}-\sqrt{3} n_{y}}{2},\frac{\sqrt{3} n_{x}+n_{y}}{2},0)}{0}{0}{(\frac{\sqrt{3} P_{1}-P_{2}}{2},\frac{-P_{1}-\sqrt{3} P_{2}}{2},0)}{(0,0,-M_{1})}
  \MOOJointRow{\{\Theta\mathbin{\Vert} C_{23}^{'}\}}{(\frac{-n_{x}+\sqrt{3} n_{y}}{2},\frac{\sqrt{3} n_{x}+n_{y}}{2},0)}{0}{0}{(\frac{\sqrt{3} P_{1}-P_{2}}{2},\frac{P_{1}+\sqrt{3} P_{2}}{2},0)}{(0,0,M_{1})}
  \MOOJointRow{\{\Theta\mathbin{\Vert} C_{2x}\}}{(n_{x},-n_{y},0)}{0}{0}{(P_{2},-P_{1},0)}{(0,0,M_{1})}
  \MOOJointRow{\{\Theta\mathbin{\Vert} C_{22}^{'}\}}{(\frac{-n_{x}-\sqrt{3} n_{y}}{2},\frac{-\sqrt{3} n_{x}+n_{y}}{2},0)}{0}{0}{(\frac{-\sqrt{3} P_{1}-P_{2}}{2},\frac{P_{1}-\sqrt{3} P_{2}}{2},0)}{(0,0,M_{1})}
}
\MOOJointClass{12}{f}{\(G_{f}=\bigl\{\)\(\{E\mathbin{\Vert} E\}\),\allowbreak{} \(\{C_{2\perp}\Theta\mathbin{\Vert} \sigma_{v3}\}\)\(\bigr\}\)}{
  \MOOJointRow{\{E\mathbin{\Vert} E\}}{(n_{x},\sqrt{3} n_{x},n_{z})}{0}{B}{(\frac{P_{2}}{\sqrt{3}},P_{2},P_{1})}{(\frac{M_{2}}{\sqrt{3}},M_{2},M_{1})}
  \MOOJointRow{\{E\mathbin{\Vert} C_{3}^{+}\}}{(-2 n_{x},0,n_{z})}{0}{B}{(\frac{-2 P_{2}}{\sqrt{3}},0,P_{1})}{(\frac{-2 M_{2}}{\sqrt{3}},0,M_{1})}
  \MOOJointRow{\{E\mathbin{\Vert} C_{3}^{-}\}}{(n_{x},-\sqrt{3} n_{x},n_{z})}{0}{B}{(\frac{P_{2}}{\sqrt{3}},-P_{2},P_{1})}{(\frac{M_{2}}{\sqrt{3}},-M_{2},M_{1})}
  \MOOJointRow{\{E\mathbin{\Vert} \sigma_{v3}\}}{(-n_{x},-\sqrt{3} n_{x},-n_{z})}{0}{-B}{(\frac{P_{2}}{\sqrt{3}},P_{2},P_{1})}{(-\frac{M_{2}}{\sqrt{3}},-M_{2},-M_{1})}
  \MOOJointRow{\{E\mathbin{\Vert} \sigma_{y}\}}{(-n_{x},\sqrt{3} n_{x},-n_{z})}{0}{-B}{(\frac{P_{2}}{\sqrt{3}},-P_{2},P_{1})}{(-\frac{M_{2}}{\sqrt{3}},M_{2},-M_{1})}
  \MOOJointRow{\{E\mathbin{\Vert} \sigma_{v2}\}}{(2 n_{x},0,-n_{z})}{0}{-B}{(\frac{-2 P_{2}}{\sqrt{3}},0,P_{1})}{(\frac{2 M_{2}}{\sqrt{3}},0,-M_{1})}
  \MOOJointRow{\{\Theta\mathbin{\Vert} \sigma_{z}\}}{(-n_{x},-\sqrt{3} n_{x},n_{z})}{0}{B}{(\frac{P_{2}}{\sqrt{3}},P_{2},-P_{1})}{(\frac{M_{2}}{\sqrt{3}},M_{2},-M_{1})}
  \MOOJointRow{\{\Theta\mathbin{\Vert} S_{3}^{+}\}}{(2 n_{x},0,n_{z})}{0}{B}{(\frac{-2 P_{2}}{\sqrt{3}},0,-P_{1})}{(\frac{-2 M_{2}}{\sqrt{3}},0,-M_{1})}
  \MOOJointRow{\{\Theta\mathbin{\Vert} S_{3}^{-}\}}{(-n_{x},\sqrt{3} n_{x},n_{z})}{0}{B}{(\frac{P_{2}}{\sqrt{3}},-P_{2},-P_{1})}{(\frac{M_{2}}{\sqrt{3}},-M_{2},-M_{1})}
  \MOOJointRow{\{\Theta\mathbin{\Vert} C_{23}^{'}\}}{(n_{x},\sqrt{3} n_{x},-n_{z})}{0}{-B}{(\frac{P_{2}}{\sqrt{3}},P_{2},-P_{1})}{(-\frac{M_{2}}{\sqrt{3}},-M_{2},M_{1})}
  \MOOJointRow{\{\Theta\mathbin{\Vert} C_{2x}\}}{(n_{x},-\sqrt{3} n_{x},-n_{z})}{0}{-B}{(\frac{P_{2}}{\sqrt{3}},-P_{2},-P_{1})}{(-\frac{M_{2}}{\sqrt{3}},M_{2},M_{1})}
  \MOOJointRow{\{\Theta\mathbin{\Vert} C_{22}^{'}\}}{(-2 n_{x},0,-n_{z})}{0}{-B}{(\frac{-2 P_{2}}{\sqrt{3}},0,-P_{1})}{(\frac{2 M_{2}}{\sqrt{3}},0,M_{1})}
}
\MOOJointClass{24}{g}{\(G_{g}=\bigl\{\)\(\{E\mathbin{\Vert} E\}\)\(\bigr\}\)}{
  \MOOJointRow{\{E\mathbin{\Vert} E\}}{(n_{x},n_{y},n_{z})}{A}{B}{(P_{3},P_{2},P_{1})}{(M_{3},M_{2},M_{1})}
  \MOOJointRow{\{E\mathbin{\Vert} C_{3}^{+}\}}{(\frac{-n_{x}-\sqrt{3} n_{y}}{2},\frac{\sqrt{3} n_{x}-n_{y}}{2},n_{z})}{A}{B}{(\frac{-\sqrt{3} P_{2}-P_{3}}{2},\frac{-P_{2}+\sqrt{3} P_{3}}{2},P_{1})}{(\frac{-\sqrt{3} M_{2}-M_{3}}{2},\frac{-M_{2}+\sqrt{3} M_{3}}{2},M_{1})}
  \MOOJointRow{\{E\mathbin{\Vert} C_{3}^{-}\}}{(\frac{-n_{x}+\sqrt{3} n_{y}}{2},\frac{-\sqrt{3} n_{x}-n_{y}}{2},n_{z})}{A}{B}{(\frac{\sqrt{3} P_{2}-P_{3}}{2},\frac{-P_{2}-\sqrt{3} P_{3}}{2},P_{1})}{(\frac{\sqrt{3} M_{2}-M_{3}}{2},\frac{-M_{2}-\sqrt{3} M_{3}}{2},M_{1})}
  \MOOJointRow{\{E\mathbin{\Vert} \sigma_{v3}\}}{(\frac{n_{x}-\sqrt{3} n_{y}}{2},\frac{-\sqrt{3} n_{x}-n_{y}}{2},-n_{z})}{-A}{-B}{(\frac{\sqrt{3} P_{2}-P_{3}}{2},\frac{P_{2}+\sqrt{3} P_{3}}{2},P_{1})}{(\frac{-\sqrt{3} M_{2}+M_{3}}{2},\frac{-M_{2}-\sqrt{3} M_{3}}{2},-M_{1})}
  \MOOJointRow{\{E\mathbin{\Vert} \sigma_{y}\}}{(-n_{x},n_{y},-n_{z})}{-A}{-B}{(P_{3},-P_{2},P_{1})}{(-M_{3},M_{2},-M_{1})}
  \MOOJointRow{\{E\mathbin{\Vert} \sigma_{v2}\}}{(\frac{n_{x}+\sqrt{3} n_{y}}{2},\frac{\sqrt{3} n_{x}-n_{y}}{2},-n_{z})}{-A}{-B}{(\frac{-\sqrt{3} P_{2}-P_{3}}{2},\frac{P_{2}-\sqrt{3} P_{3}}{2},P_{1})}{(\frac{\sqrt{3} M_{2}+M_{3}}{2},\frac{-M_{2}+\sqrt{3} M_{3}}{2},-M_{1})}
  \MOOJointRow{\{\Theta\mathbin{\Vert} \sigma_{z}\}}{(-n_{x},-n_{y},n_{z})}{-A}{B}{(P_{3},P_{2},-P_{1})}{(M_{3},M_{2},-M_{1})}
  \MOOJointRow{\{\Theta\mathbin{\Vert} S_{3}^{+}\}}{(\frac{n_{x}+\sqrt{3} n_{y}}{2},\frac{-\sqrt{3} n_{x}+n_{y}}{2},n_{z})}{-A}{B}{(\frac{-\sqrt{3} P_{2}-P_{3}}{2},\frac{-P_{2}+\sqrt{3} P_{3}}{2},-P_{1})}{(\frac{-\sqrt{3} M_{2}-M_{3}}{2},\frac{-M_{2}+\sqrt{3} M_{3}}{2},-M_{1})}
  \MOOJointRow{\{\Theta\mathbin{\Vert} S_{3}^{-}\}}{(\frac{n_{x}-\sqrt{3} n_{y}}{2},\frac{\sqrt{3} n_{x}+n_{y}}{2},n_{z})}{-A}{B}{(\frac{\sqrt{3} P_{2}-P_{3}}{2},\frac{-P_{2}-\sqrt{3} P_{3}}{2},-P_{1})}{(\frac{\sqrt{3} M_{2}-M_{3}}{2},\frac{-M_{2}-\sqrt{3} M_{3}}{2},-M_{1})}
  \MOOJointRow{\{\Theta\mathbin{\Vert} C_{23}^{'}\}}{(\frac{-n_{x}+\sqrt{3} n_{y}}{2},\frac{\sqrt{3} n_{x}+n_{y}}{2},-n_{z})}{A}{-B}{(\frac{\sqrt{3} P_{2}-P_{3}}{2},\frac{P_{2}+\sqrt{3} P_{3}}{2},-P_{1})}{(\frac{-\sqrt{3} M_{2}+M_{3}}{2},\frac{-M_{2}-\sqrt{3} M_{3}}{2},M_{1})}
  \MOOJointRow{\{\Theta\mathbin{\Vert} C_{2x}\}}{(n_{x},-n_{y},-n_{z})}{A}{-B}{(P_{3},-P_{2},-P_{1})}{(-M_{3},M_{2},M_{1})}
  \MOOJointRow{\{\Theta\mathbin{\Vert} C_{22}^{'}\}}{(\frac{-n_{x}-\sqrt{3} n_{y}}{2},\frac{-\sqrt{3} n_{x}+n_{y}}{2},-n_{z})}{A}{-B}{(\frac{-\sqrt{3} P_{2}-P_{3}}{2},\frac{P_{2}-\sqrt{3} P_{3}}{2},-P_{1})}{(\frac{\sqrt{3} M_{2}+M_{3}}{2},\frac{-M_{2}+\sqrt{3} M_{3}}{2},M_{1})}
  \MOOJointRow{\{C_{2\perp}\Theta\mathbin{\Vert} E\}}{(-n_{x},-n_{y},-n_{z})}{A}{-B}{(P_{3},P_{2},P_{1})}{(-M_{3},-M_{2},-M_{1})}
  \MOOJointRow{\{C_{2\perp}\Theta\mathbin{\Vert} C_{3}^{+}\}}{(\frac{n_{x}+\sqrt{3} n_{y}}{2},\frac{-\sqrt{3} n_{x}+n_{y}}{2},-n_{z})}{A}{-B}{(\frac{-\sqrt{3} P_{2}-P_{3}}{2},\frac{-P_{2}+\sqrt{3} P_{3}}{2},P_{1})}{(\frac{\sqrt{3} M_{2}+M_{3}}{2},\frac{M_{2}-\sqrt{3} M_{3}}{2},-M_{1})}
  \MOOJointRow{\{C_{2\perp}\Theta\mathbin{\Vert} C_{3}^{-}\}}{(\frac{n_{x}-\sqrt{3} n_{y}}{2},\frac{\sqrt{3} n_{x}+n_{y}}{2},-n_{z})}{A}{-B}{(\frac{\sqrt{3} P_{2}-P_{3}}{2},\frac{-P_{2}-\sqrt{3} P_{3}}{2},P_{1})}{(\frac{-\sqrt{3} M_{2}+M_{3}}{2},\frac{M_{2}+\sqrt{3} M_{3}}{2},-M_{1})}
  \MOOJointRow{\{C_{2\perp}\Theta\mathbin{\Vert} \sigma_{v3}\}}{(\frac{-n_{x}+\sqrt{3} n_{y}}{2},\frac{\sqrt{3} n_{x}+n_{y}}{2},n_{z})}{-A}{B}{(\frac{\sqrt{3} P_{2}-P_{3}}{2},\frac{P_{2}+\sqrt{3} P_{3}}{2},P_{1})}{(\frac{\sqrt{3} M_{2}-M_{3}}{2},\frac{M_{2}+\sqrt{3} M_{3}}{2},M_{1})}
  \MOOJointRow{\{C_{2\perp}\Theta\mathbin{\Vert} \sigma_{y}\}}{(n_{x},-n_{y},n_{z})}{-A}{B}{(P_{3},-P_{2},P_{1})}{(M_{3},-M_{2},M_{1})}
  \MOOJointRow{\{C_{2\perp}\Theta\mathbin{\Vert} \sigma_{v2}\}}{(\frac{-n_{x}-\sqrt{3} n_{y}}{2},\frac{-\sqrt{3} n_{x}+n_{y}}{2},n_{z})}{-A}{B}{(\frac{-\sqrt{3} P_{2}-P_{3}}{2},\frac{P_{2}-\sqrt{3} P_{3}}{2},P_{1})}{(\frac{-\sqrt{3} M_{2}-M_{3}}{2},\frac{M_{2}-\sqrt{3} M_{3}}{2},M_{1})}
  \MOOJointRow{\{C_{2\perp}\mathbin{\Vert} \sigma_{z}\}}{(n_{x},n_{y},-n_{z})}{-A}{-B}{(P_{3},P_{2},-P_{1})}{(-M_{3},-M_{2},M_{1})}
  \MOOJointRow{\{C_{2\perp}\mathbin{\Vert} S_{3}^{+}\}}{(\frac{-n_{x}-\sqrt{3} n_{y}}{2},\frac{\sqrt{3} n_{x}-n_{y}}{2},-n_{z})}{-A}{-B}{(\frac{-\sqrt{3} P_{2}-P_{3}}{2},\frac{-P_{2}+\sqrt{3} P_{3}}{2},-P_{1})}{(\frac{\sqrt{3} M_{2}+M_{3}}{2},\frac{M_{2}-\sqrt{3} M_{3}}{2},M_{1})}
  \MOOJointRow{\{C_{2\perp}\mathbin{\Vert} S_{3}^{-}\}}{(\frac{-n_{x}+\sqrt{3} n_{y}}{2},\frac{-\sqrt{3} n_{x}-n_{y}}{2},-n_{z})}{-A}{-B}{(\frac{\sqrt{3} P_{2}-P_{3}}{2},\frac{-P_{2}-\sqrt{3} P_{3}}{2},-P_{1})}{(\frac{-\sqrt{3} M_{2}+M_{3}}{2},\frac{M_{2}+\sqrt{3} M_{3}}{2},M_{1})}
  \MOOJointRow{\{C_{2\perp}\mathbin{\Vert} C_{23}^{'}\}}{(\frac{n_{x}-\sqrt{3} n_{y}}{2},\frac{-\sqrt{3} n_{x}-n_{y}}{2},n_{z})}{A}{B}{(\frac{\sqrt{3} P_{2}-P_{3}}{2},\frac{P_{2}+\sqrt{3} P_{3}}{2},-P_{1})}{(\frac{\sqrt{3} M_{2}-M_{3}}{2},\frac{M_{2}+\sqrt{3} M_{3}}{2},-M_{1})}
  \MOOJointRow{\{C_{2\perp}\mathbin{\Vert} C_{2x}\}}{(-n_{x},n_{y},n_{z})}{A}{B}{(P_{3},-P_{2},-P_{1})}{(M_{3},-M_{2},-M_{1})}
  \MOOJointRow{\{C_{2\perp}\mathbin{\Vert} C_{22}^{'}\}}{(\frac{n_{x}+\sqrt{3} n_{y}}{2},\frac{\sqrt{3} n_{x}-n_{y}}{2},n_{z})}{A}{B}{(\frac{-\sqrt{3} P_{2}-P_{3}}{2},\frac{P_{2}-\sqrt{3} P_{3}}{2},-P_{1})}{(\frac{-\sqrt{3} M_{2}-M_{3}}{2},\frac{M_{2}-\sqrt{3} M_{3}}{2},-M_{1})}
}
\MOOJointEndTable

\MOOJointTable{Wyckoff MOOs and tensorial forms for \mbox{\texttt{187.1.2.3.L}}, \mbox{\texttt{188.1.2.3.L}}}{tab:magnetic-orientation-143,tab:moo-responses-143}
\MOOJointClass{2}{a}{\(G_{a}=\bigl\{\)\(\{E\mathbin{\Vert} E\}\),\allowbreak{} \(\{E\mathbin{\Vert} C_{3}^{+}\}\),\allowbreak{} \(\{E\mathbin{\Vert} C_{3}^{-}\}\),\allowbreak{} \(\{\Theta\mathbin{\Vert} \sigma_{z}\}\),\allowbreak{} \(\{\Theta\mathbin{\Vert} S_{3}^{+}\}\),\allowbreak{} \(\{\Theta\mathbin{\Vert} S_{3}^{-}\}\),\allowbreak{} \(\{C_{2\perp}\Theta\mathbin{\Vert} C_{23}^{'}\}\),\allowbreak{} \(\{C_{2\perp}\Theta\mathbin{\Vert} C_{2x}\}\),\allowbreak{} \(\{C_{2\perp}\Theta\mathbin{\Vert} C_{22}^{'}\}\),\allowbreak{} \(\{C_{2\perp}\mathbin{\Vert} \sigma_{v3}\}\),\allowbreak{} \(\{C_{2\perp}\mathbin{\Vert} \sigma_{y}\}\),\allowbreak{} \(\{C_{2\perp}\mathbin{\Vert} \sigma_{v2}\}\)\(\bigr\}\)}{
  \MOOJointRow{\{E\mathbin{\Vert} E\}}{(0,0,1)}{0}{0}{(0,0,0)}{(0,0,0)}
  \MOOJointRow{\{E\mathbin{\Vert} C_{23}^{'}\}}{(0,0,-1)}{0}{0}{(0,0,0)}{(0,0,0)}
}
\MOOJointClass{6}{b}{\(G_{b}=\bigl\{\)\(\{E\mathbin{\Vert} E\}\),\allowbreak{} \(\{E\mathbin{\Vert} C_{23}^{'}\}\),\allowbreak{} \(\{C_{2\perp}\mathbin{\Vert} \sigma_{z}\}\),\allowbreak{} \(\{C_{2\perp}\mathbin{\Vert} \sigma_{v3}\}\)\(\bigr\}\)}{
  \MOOJointRow{\{E\mathbin{\Vert} E\}}{(1,\sqrt{3},0)}{0}{0}{(\frac{P_{1}}{\sqrt{3}},P_{1},0)}{(0,0,0)}
  \MOOJointRow{\{E\mathbin{\Vert} C_{3}^{+}\}}{(-2,0,0)}{0}{0}{(\frac{-2 P_{1}}{\sqrt{3}},0,0)}{(0,0,0)}
  \MOOJointRow{\{E\mathbin{\Vert} C_{3}^{-}\}}{(1,-\sqrt{3},0)}{0}{0}{(\frac{P_{1}}{\sqrt{3}},-P_{1},0)}{(0,0,0)}
  \MOOJointRow{\{\Theta\mathbin{\Vert} \sigma_{z}\}}{(-1,-\sqrt{3},0)}{0}{0}{(\frac{P_{1}}{\sqrt{3}},P_{1},0)}{(0,0,0)}
  \MOOJointRow{\{\Theta\mathbin{\Vert} S_{3}^{+}\}}{(2,0,0)}{0}{0}{(\frac{-2 P_{1}}{\sqrt{3}},0,0)}{(0,0,0)}
  \MOOJointRow{\{\Theta\mathbin{\Vert} S_{3}^{-}\}}{(-1,\sqrt{3},0)}{0}{0}{(\frac{P_{1}}{\sqrt{3}},-P_{1},0)}{(0,0,0)}
}
\MOOJointClass{6}{c}{\(G_{c}=\bigl\{\)\(\{E\mathbin{\Vert} E\}\),\allowbreak{} \(\{\Theta\mathbin{\Vert} \sigma_{v3}\}\),\allowbreak{} \(\{C_{2\perp}\Theta\mathbin{\Vert} C_{23}^{'}\}\),\allowbreak{} \(\{C_{2\perp}\mathbin{\Vert} \sigma_{z}\}\)\(\bigr\}\)}{
  \MOOJointRow{\{E\mathbin{\Vert} E\}}{(\sqrt{3},-1,0)}{0}{0}{(\frac{P_{1}}{\sqrt{3}},P_{1},0)}{(0,0,M_{1})}
  \MOOJointRow{\{E\mathbin{\Vert} C_{3}^{+}\}}{(0,2,0)}{0}{0}{(\frac{-2 P_{1}}{\sqrt{3}},0,0)}{(0,0,M_{1})}
  \MOOJointRow{\{E\mathbin{\Vert} C_{3}^{-}\}}{(-\sqrt{3},-1,0)}{0}{0}{(\frac{P_{1}}{\sqrt{3}},-P_{1},0)}{(0,0,M_{1})}
  \MOOJointRow{\{E\mathbin{\Vert} C_{23}^{'}\}}{(-\sqrt{3},1,0)}{0}{0}{(\frac{P_{1}}{\sqrt{3}},P_{1},0)}{(0,0,-M_{1})}
  \MOOJointRow{\{E\mathbin{\Vert} C_{2x}\}}{(\sqrt{3},1,0)}{0}{0}{(\frac{P_{1}}{\sqrt{3}},-P_{1},0)}{(0,0,-M_{1})}
  \MOOJointRow{\{E\mathbin{\Vert} C_{22}^{'}\}}{(0,-2,0)}{0}{0}{(\frac{-2 P_{1}}{\sqrt{3}},0,0)}{(0,0,-M_{1})}
}
\MOOJointClass{12}{d}{\(G_{d}=\bigl\{\)\(\{E\mathbin{\Vert} E\}\),\allowbreak{} \(\{C_{2\perp}\Theta\mathbin{\Vert} C_{23}^{'}\}\)\(\bigr\}\)}{
  \MOOJointRow{\{E\mathbin{\Vert} E\}}{(\sqrt{3} n_{x},-n_{x},n_{z})}{A}{0}{(\frac{P_{1}}{\sqrt{3}},P_{1},0)}{(-\sqrt{3} M_{2},M_{2},M_{1})}
  \MOOJointRow{\{E\mathbin{\Vert} C_{3}^{+}\}}{(0,2 n_{x},n_{z})}{A}{0}{(\frac{-2 P_{1}}{\sqrt{3}},0,0)}{(0,-2 M_{2},M_{1})}
  \MOOJointRow{\{E\mathbin{\Vert} C_{3}^{-}\}}{(-\sqrt{3} n_{x},-n_{x},n_{z})}{A}{0}{(\frac{P_{1}}{\sqrt{3}},-P_{1},0)}{(\sqrt{3} M_{2},M_{2},M_{1})}
  \MOOJointRow{\{E\mathbin{\Vert} C_{23}^{'}\}}{(-\sqrt{3} n_{x},n_{x},-n_{z})}{A}{0}{(\frac{P_{1}}{\sqrt{3}},P_{1},0)}{(\sqrt{3} M_{2},-M_{2},-M_{1})}
  \MOOJointRow{\{E\mathbin{\Vert} C_{2x}\}}{(\sqrt{3} n_{x},n_{x},-n_{z})}{A}{0}{(\frac{P_{1}}{\sqrt{3}},-P_{1},0)}{(-\sqrt{3} M_{2},-M_{2},-M_{1})}
  \MOOJointRow{\{E\mathbin{\Vert} C_{22}^{'}\}}{(0,-2 n_{x},-n_{z})}{A}{0}{(\frac{-2 P_{1}}{\sqrt{3}},0,0)}{(0,2 M_{2},-M_{1})}
  \MOOJointRow{\{\Theta\mathbin{\Vert} \sigma_{z}\}}{(-\sqrt{3} n_{x},n_{x},n_{z})}{-A}{0}{(\frac{P_{1}}{\sqrt{3}},P_{1},0)}{(-\sqrt{3} M_{2},M_{2},-M_{1})}
  \MOOJointRow{\{\Theta\mathbin{\Vert} S_{3}^{+}\}}{(0,-2 n_{x},n_{z})}{-A}{0}{(\frac{-2 P_{1}}{\sqrt{3}},0,0)}{(0,-2 M_{2},-M_{1})}
  \MOOJointRow{\{\Theta\mathbin{\Vert} S_{3}^{-}\}}{(\sqrt{3} n_{x},n_{x},n_{z})}{-A}{0}{(\frac{P_{1}}{\sqrt{3}},-P_{1},0)}{(\sqrt{3} M_{2},M_{2},-M_{1})}
  \MOOJointRow{\{\Theta\mathbin{\Vert} \sigma_{v3}\}}{(\sqrt{3} n_{x},-n_{x},-n_{z})}{-A}{0}{(\frac{P_{1}}{\sqrt{3}},P_{1},0)}{(\sqrt{3} M_{2},-M_{2},M_{1})}
  \MOOJointRow{\{\Theta\mathbin{\Vert} \sigma_{y}\}}{(-\sqrt{3} n_{x},-n_{x},-n_{z})}{-A}{0}{(\frac{P_{1}}{\sqrt{3}},-P_{1},0)}{(-\sqrt{3} M_{2},-M_{2},M_{1})}
  \MOOJointRow{\{\Theta\mathbin{\Vert} \sigma_{v2}\}}{(0,2 n_{x},-n_{z})}{-A}{0}{(\frac{-2 P_{1}}{\sqrt{3}},0,0)}{(0,2 M_{2},M_{1})}
}
\MOOJointClass{12}{e}{\(G_{e}=\bigl\{\)\(\{E\mathbin{\Vert} E\}\),\allowbreak{} \(\{C_{2\perp}\mathbin{\Vert} \sigma_{z}\}\)\(\bigr\}\)}{
  \MOOJointRow{\{E\mathbin{\Vert} E\}}{(n_{x},n_{y},0)}{0}{0}{(P_{2},P_{1},0)}{(0,0,M_{1})}
  \MOOJointRow{\{E\mathbin{\Vert} C_{3}^{+}\}}{(\frac{-n_{x}-\sqrt{3} n_{y}}{2},\frac{\sqrt{3} n_{x}-n_{y}}{2},0)}{0}{0}{(\frac{-\sqrt{3} P_{1}-P_{2}}{2},\frac{-P_{1}+\sqrt{3} P_{2}}{2},0)}{(0,0,M_{1})}
  \MOOJointRow{\{E\mathbin{\Vert} C_{3}^{-}\}}{(\frac{-n_{x}+\sqrt{3} n_{y}}{2},\frac{-\sqrt{3} n_{x}-n_{y}}{2},0)}{0}{0}{(\frac{\sqrt{3} P_{1}-P_{2}}{2},\frac{-P_{1}-\sqrt{3} P_{2}}{2},0)}{(0,0,M_{1})}
  \MOOJointRow{\{E\mathbin{\Vert} C_{23}^{'}\}}{(\frac{-n_{x}+\sqrt{3} n_{y}}{2},\frac{\sqrt{3} n_{x}+n_{y}}{2},0)}{0}{0}{(\frac{\sqrt{3} P_{1}-P_{2}}{2},\frac{P_{1}+\sqrt{3} P_{2}}{2},0)}{(0,0,-M_{1})}
  \MOOJointRow{\{E\mathbin{\Vert} C_{2x}\}}{(n_{x},-n_{y},0)}{0}{0}{(P_{2},-P_{1},0)}{(0,0,-M_{1})}
  \MOOJointRow{\{E\mathbin{\Vert} C_{22}^{'}\}}{(\frac{-n_{x}-\sqrt{3} n_{y}}{2},\frac{-\sqrt{3} n_{x}+n_{y}}{2},0)}{0}{0}{(\frac{-\sqrt{3} P_{1}-P_{2}}{2},\frac{P_{1}-\sqrt{3} P_{2}}{2},0)}{(0,0,-M_{1})}
  \MOOJointRow{\{\Theta\mathbin{\Vert} \sigma_{z}\}}{(-n_{x},-n_{y},0)}{0}{0}{(P_{2},P_{1},0)}{(0,0,-M_{1})}
  \MOOJointRow{\{\Theta\mathbin{\Vert} S_{3}^{+}\}}{(\frac{n_{x}+\sqrt{3} n_{y}}{2},\frac{-\sqrt{3} n_{x}+n_{y}}{2},0)}{0}{0}{(\frac{-\sqrt{3} P_{1}-P_{2}}{2},\frac{-P_{1}+\sqrt{3} P_{2}}{2},0)}{(0,0,-M_{1})}
  \MOOJointRow{\{\Theta\mathbin{\Vert} S_{3}^{-}\}}{(\frac{n_{x}-\sqrt{3} n_{y}}{2},\frac{\sqrt{3} n_{x}+n_{y}}{2},0)}{0}{0}{(\frac{\sqrt{3} P_{1}-P_{2}}{2},\frac{-P_{1}-\sqrt{3} P_{2}}{2},0)}{(0,0,-M_{1})}
  \MOOJointRow{\{\Theta\mathbin{\Vert} \sigma_{v3}\}}{(\frac{n_{x}-\sqrt{3} n_{y}}{2},\frac{-\sqrt{3} n_{x}-n_{y}}{2},0)}{0}{0}{(\frac{\sqrt{3} P_{1}-P_{2}}{2},\frac{P_{1}+\sqrt{3} P_{2}}{2},0)}{(0,0,M_{1})}
  \MOOJointRow{\{\Theta\mathbin{\Vert} \sigma_{y}\}}{(-n_{x},n_{y},0)}{0}{0}{(P_{2},-P_{1},0)}{(0,0,M_{1})}
  \MOOJointRow{\{\Theta\mathbin{\Vert} \sigma_{v2}\}}{(\frac{n_{x}+\sqrt{3} n_{y}}{2},\frac{\sqrt{3} n_{x}-n_{y}}{2},0)}{0}{0}{(\frac{-\sqrt{3} P_{1}-P_{2}}{2},\frac{P_{1}-\sqrt{3} P_{2}}{2},0)}{(0,0,M_{1})}
}
\MOOJointClass{12}{f}{\(G_{f}=\bigl\{\)\(\{E\mathbin{\Vert} E\}\),\allowbreak{} \(\{C_{2\perp}\mathbin{\Vert} \sigma_{v3}\}\)\(\bigr\}\)}{
  \MOOJointRow{\{E\mathbin{\Vert} E\}}{(n_{x},\sqrt{3} n_{x},n_{z})}{0}{0}{(\frac{P_{2}}{\sqrt{3}},P_{2},P_{1})}{(-\sqrt{3} M_{1},M_{1},0)}
  \MOOJointRow{\{E\mathbin{\Vert} C_{3}^{+}\}}{(-2 n_{x},0,n_{z})}{0}{0}{(\frac{-2 P_{2}}{\sqrt{3}},0,P_{1})}{(0,-2 M_{1},0)}
  \MOOJointRow{\{E\mathbin{\Vert} C_{3}^{-}\}}{(n_{x},-\sqrt{3} n_{x},n_{z})}{0}{0}{(\frac{P_{2}}{\sqrt{3}},-P_{2},P_{1})}{(\sqrt{3} M_{1},M_{1},0)}
  \MOOJointRow{\{E\mathbin{\Vert} C_{23}^{'}\}}{(n_{x},\sqrt{3} n_{x},-n_{z})}{0}{0}{(\frac{P_{2}}{\sqrt{3}},P_{2},-P_{1})}{(\sqrt{3} M_{1},-M_{1},0)}
  \MOOJointRow{\{E\mathbin{\Vert} C_{2x}\}}{(n_{x},-\sqrt{3} n_{x},-n_{z})}{0}{0}{(\frac{P_{2}}{\sqrt{3}},-P_{2},-P_{1})}{(-\sqrt{3} M_{1},-M_{1},0)}
  \MOOJointRow{\{E\mathbin{\Vert} C_{22}^{'}\}}{(-2 n_{x},0,-n_{z})}{0}{0}{(\frac{-2 P_{2}}{\sqrt{3}},0,-P_{1})}{(0,2 M_{1},0)}
  \MOOJointRow{\{\Theta\mathbin{\Vert} \sigma_{z}\}}{(-n_{x},-\sqrt{3} n_{x},n_{z})}{0}{0}{(\frac{P_{2}}{\sqrt{3}},P_{2},-P_{1})}{(-\sqrt{3} M_{1},M_{1},0)}
  \MOOJointRow{\{\Theta\mathbin{\Vert} S_{3}^{+}\}}{(2 n_{x},0,n_{z})}{0}{0}{(\frac{-2 P_{2}}{\sqrt{3}},0,-P_{1})}{(0,-2 M_{1},0)}
  \MOOJointRow{\{\Theta\mathbin{\Vert} S_{3}^{-}\}}{(-n_{x},\sqrt{3} n_{x},n_{z})}{0}{0}{(\frac{P_{2}}{\sqrt{3}},-P_{2},-P_{1})}{(\sqrt{3} M_{1},M_{1},0)}
  \MOOJointRow{\{\Theta\mathbin{\Vert} \sigma_{v3}\}}{(-n_{x},-\sqrt{3} n_{x},-n_{z})}{0}{0}{(\frac{P_{2}}{\sqrt{3}},P_{2},P_{1})}{(\sqrt{3} M_{1},-M_{1},0)}
  \MOOJointRow{\{\Theta\mathbin{\Vert} \sigma_{y}\}}{(-n_{x},\sqrt{3} n_{x},-n_{z})}{0}{0}{(\frac{P_{2}}{\sqrt{3}},-P_{2},P_{1})}{(-\sqrt{3} M_{1},-M_{1},0)}
  \MOOJointRow{\{\Theta\mathbin{\Vert} \sigma_{v2}\}}{(2 n_{x},0,-n_{z})}{0}{0}{(\frac{-2 P_{2}}{\sqrt{3}},0,P_{1})}{(0,2 M_{1},0)}
}
\MOOJointClass{24}{g}{\(G_{g}=\bigl\{\)\(\{E\mathbin{\Vert} E\}\)\(\bigr\}\)}{
  \MOOJointRow{\{E\mathbin{\Vert} E\}}{(n_{x},n_{y},n_{z})}{A}{B}{(P_{3},P_{2},P_{1})}{(M_{3},M_{2},M_{1})}
  \MOOJointRow{\{E\mathbin{\Vert} C_{3}^{+}\}}{(\frac{-n_{x}-\sqrt{3} n_{y}}{2},\frac{\sqrt{3} n_{x}-n_{y}}{2},n_{z})}{A}{B}{(\frac{-\sqrt{3} P_{2}-P_{3}}{2},\frac{-P_{2}+\sqrt{3} P_{3}}{2},P_{1})}{(\frac{-\sqrt{3} M_{2}-M_{3}}{2},\frac{-M_{2}+\sqrt{3} M_{3}}{2},M_{1})}
  \MOOJointRow{\{E\mathbin{\Vert} C_{3}^{-}\}}{(\frac{-n_{x}+\sqrt{3} n_{y}}{2},\frac{-\sqrt{3} n_{x}-n_{y}}{2},n_{z})}{A}{B}{(\frac{\sqrt{3} P_{2}-P_{3}}{2},\frac{-P_{2}-\sqrt{3} P_{3}}{2},P_{1})}{(\frac{\sqrt{3} M_{2}-M_{3}}{2},\frac{-M_{2}-\sqrt{3} M_{3}}{2},M_{1})}
  \MOOJointRow{\{E\mathbin{\Vert} C_{23}^{'}\}}{(\frac{-n_{x}+\sqrt{3} n_{y}}{2},\frac{\sqrt{3} n_{x}+n_{y}}{2},-n_{z})}{A}{B}{(\frac{\sqrt{3} P_{2}-P_{3}}{2},\frac{P_{2}+\sqrt{3} P_{3}}{2},-P_{1})}{(\frac{\sqrt{3} M_{2}-M_{3}}{2},\frac{M_{2}+\sqrt{3} M_{3}}{2},-M_{1})}
  \MOOJointRow{\{E\mathbin{\Vert} C_{2x}\}}{(n_{x},-n_{y},-n_{z})}{A}{B}{(P_{3},-P_{2},-P_{1})}{(M_{3},-M_{2},-M_{1})}
  \MOOJointRow{\{E\mathbin{\Vert} C_{22}^{'}\}}{(\frac{-n_{x}-\sqrt{3} n_{y}}{2},\frac{-\sqrt{3} n_{x}+n_{y}}{2},-n_{z})}{A}{B}{(\frac{-\sqrt{3} P_{2}-P_{3}}{2},\frac{P_{2}-\sqrt{3} P_{3}}{2},-P_{1})}{(\frac{-\sqrt{3} M_{2}-M_{3}}{2},\frac{M_{2}-\sqrt{3} M_{3}}{2},-M_{1})}
  \MOOJointRow{\{\Theta\mathbin{\Vert} \sigma_{z}\}}{(-n_{x},-n_{y},n_{z})}{-A}{B}{(P_{3},P_{2},-P_{1})}{(M_{3},M_{2},-M_{1})}
  \MOOJointRow{\{\Theta\mathbin{\Vert} S_{3}^{+}\}}{(\frac{n_{x}+\sqrt{3} n_{y}}{2},\frac{-\sqrt{3} n_{x}+n_{y}}{2},n_{z})}{-A}{B}{(\frac{-\sqrt{3} P_{2}-P_{3}}{2},\frac{-P_{2}+\sqrt{3} P_{3}}{2},-P_{1})}{(\frac{-\sqrt{3} M_{2}-M_{3}}{2},\frac{-M_{2}+\sqrt{3} M_{3}}{2},-M_{1})}
  \MOOJointRow{\{\Theta\mathbin{\Vert} S_{3}^{-}\}}{(\frac{n_{x}-\sqrt{3} n_{y}}{2},\frac{\sqrt{3} n_{x}+n_{y}}{2},n_{z})}{-A}{B}{(\frac{\sqrt{3} P_{2}-P_{3}}{2},\frac{-P_{2}-\sqrt{3} P_{3}}{2},-P_{1})}{(\frac{\sqrt{3} M_{2}-M_{3}}{2},\frac{-M_{2}-\sqrt{3} M_{3}}{2},-M_{1})}
  \MOOJointRow{\{\Theta\mathbin{\Vert} \sigma_{v3}\}}{(\frac{n_{x}-\sqrt{3} n_{y}}{2},\frac{-\sqrt{3} n_{x}-n_{y}}{2},-n_{z})}{-A}{B}{(\frac{\sqrt{3} P_{2}-P_{3}}{2},\frac{P_{2}+\sqrt{3} P_{3}}{2},P_{1})}{(\frac{\sqrt{3} M_{2}-M_{3}}{2},\frac{M_{2}+\sqrt{3} M_{3}}{2},M_{1})}
  \MOOJointRow{\{\Theta\mathbin{\Vert} \sigma_{y}\}}{(-n_{x},n_{y},-n_{z})}{-A}{B}{(P_{3},-P_{2},P_{1})}{(M_{3},-M_{2},M_{1})}
  \MOOJointRow{\{\Theta\mathbin{\Vert} \sigma_{v2}\}}{(\frac{n_{x}+\sqrt{3} n_{y}}{2},\frac{\sqrt{3} n_{x}-n_{y}}{2},-n_{z})}{-A}{B}{(\frac{-\sqrt{3} P_{2}-P_{3}}{2},\frac{P_{2}-\sqrt{3} P_{3}}{2},P_{1})}{(\frac{-\sqrt{3} M_{2}-M_{3}}{2},\frac{M_{2}-\sqrt{3} M_{3}}{2},M_{1})}
  \MOOJointRow{\{C_{2\perp}\Theta\mathbin{\Vert} E\}}{(-n_{x},-n_{y},-n_{z})}{A}{-B}{(P_{3},P_{2},P_{1})}{(-M_{3},-M_{2},-M_{1})}
  \MOOJointRow{\{C_{2\perp}\Theta\mathbin{\Vert} C_{3}^{+}\}}{(\frac{n_{x}+\sqrt{3} n_{y}}{2},\frac{-\sqrt{3} n_{x}+n_{y}}{2},-n_{z})}{A}{-B}{(\frac{-\sqrt{3} P_{2}-P_{3}}{2},\frac{-P_{2}+\sqrt{3} P_{3}}{2},P_{1})}{(\frac{\sqrt{3} M_{2}+M_{3}}{2},\frac{M_{2}-\sqrt{3} M_{3}}{2},-M_{1})}
  \MOOJointRow{\{C_{2\perp}\Theta\mathbin{\Vert} C_{3}^{-}\}}{(\frac{n_{x}-\sqrt{3} n_{y}}{2},\frac{\sqrt{3} n_{x}+n_{y}}{2},-n_{z})}{A}{-B}{(\frac{\sqrt{3} P_{2}-P_{3}}{2},\frac{-P_{2}-\sqrt{3} P_{3}}{2},P_{1})}{(\frac{-\sqrt{3} M_{2}+M_{3}}{2},\frac{M_{2}+\sqrt{3} M_{3}}{2},-M_{1})}
  \MOOJointRow{\{C_{2\perp}\Theta\mathbin{\Vert} C_{23}^{'}\}}{(\frac{n_{x}-\sqrt{3} n_{y}}{2},\frac{-\sqrt{3} n_{x}-n_{y}}{2},n_{z})}{A}{-B}{(\frac{\sqrt{3} P_{2}-P_{3}}{2},\frac{P_{2}+\sqrt{3} P_{3}}{2},-P_{1})}{(\frac{-\sqrt{3} M_{2}+M_{3}}{2},\frac{-M_{2}-\sqrt{3} M_{3}}{2},M_{1})}
  \MOOJointRow{\{C_{2\perp}\Theta\mathbin{\Vert} C_{2x}\}}{(-n_{x},n_{y},n_{z})}{A}{-B}{(P_{3},-P_{2},-P_{1})}{(-M_{3},M_{2},M_{1})}
  \MOOJointRow{\{C_{2\perp}\Theta\mathbin{\Vert} C_{22}^{'}\}}{(\frac{n_{x}+\sqrt{3} n_{y}}{2},\frac{\sqrt{3} n_{x}-n_{y}}{2},n_{z})}{A}{-B}{(\frac{-\sqrt{3} P_{2}-P_{3}}{2},\frac{P_{2}-\sqrt{3} P_{3}}{2},-P_{1})}{(\frac{\sqrt{3} M_{2}+M_{3}}{2},\frac{-M_{2}+\sqrt{3} M_{3}}{2},M_{1})}
  \MOOJointRow{\{C_{2\perp}\mathbin{\Vert} \sigma_{z}\}}{(n_{x},n_{y},-n_{z})}{-A}{-B}{(P_{3},P_{2},-P_{1})}{(-M_{3},-M_{2},M_{1})}
  \MOOJointRow{\{C_{2\perp}\mathbin{\Vert} S_{3}^{+}\}}{(\frac{-n_{x}-\sqrt{3} n_{y}}{2},\frac{\sqrt{3} n_{x}-n_{y}}{2},-n_{z})}{-A}{-B}{(\frac{-\sqrt{3} P_{2}-P_{3}}{2},\frac{-P_{2}+\sqrt{3} P_{3}}{2},-P_{1})}{(\frac{\sqrt{3} M_{2}+M_{3}}{2},\frac{M_{2}-\sqrt{3} M_{3}}{2},M_{1})}
  \MOOJointRow{\{C_{2\perp}\mathbin{\Vert} S_{3}^{-}\}}{(\frac{-n_{x}+\sqrt{3} n_{y}}{2},\frac{-\sqrt{3} n_{x}-n_{y}}{2},-n_{z})}{-A}{-B}{(\frac{\sqrt{3} P_{2}-P_{3}}{2},\frac{-P_{2}-\sqrt{3} P_{3}}{2},-P_{1})}{(\frac{-\sqrt{3} M_{2}+M_{3}}{2},\frac{M_{2}+\sqrt{3} M_{3}}{2},M_{1})}
  \MOOJointRow{\{C_{2\perp}\mathbin{\Vert} \sigma_{v3}\}}{(\frac{-n_{x}+\sqrt{3} n_{y}}{2},\frac{\sqrt{3} n_{x}+n_{y}}{2},n_{z})}{-A}{-B}{(\frac{\sqrt{3} P_{2}-P_{3}}{2},\frac{P_{2}+\sqrt{3} P_{3}}{2},P_{1})}{(\frac{-\sqrt{3} M_{2}+M_{3}}{2},\frac{-M_{2}-\sqrt{3} M_{3}}{2},-M_{1})}
  \MOOJointRow{\{C_{2\perp}\mathbin{\Vert} \sigma_{y}\}}{(n_{x},-n_{y},n_{z})}{-A}{-B}{(P_{3},-P_{2},P_{1})}{(-M_{3},M_{2},-M_{1})}
  \MOOJointRow{\{C_{2\perp}\mathbin{\Vert} \sigma_{v2}\}}{(\frac{-n_{x}-\sqrt{3} n_{y}}{2},\frac{-\sqrt{3} n_{x}+n_{y}}{2},n_{z})}{-A}{-B}{(\frac{-\sqrt{3} P_{2}-P_{3}}{2},\frac{P_{2}-\sqrt{3} P_{3}}{2},P_{1})}{(\frac{\sqrt{3} M_{2}+M_{3}}{2},\frac{-M_{2}+\sqrt{3} M_{3}}{2},-M_{1})}
}
\MOOJointEndTable

\MOOJointTable{Wyckoff MOOs and tensorial forms for \mbox{\texttt{187.2.1.1.L}}, \mbox{\texttt{187.2.1.2.L}}}{tab:magnetic-orientation-144,tab:moo-responses-144}
\MOOJointClass{2}{a}{\(G_{a}=\bigl\{\)\(\{E\mathbin{\Vert} E\}\),\allowbreak{} \(\{E\mathbin{\Vert} C_{3}^{+}\}\),\allowbreak{} \(\{E\mathbin{\Vert} C_{3}^{-}\}\),\allowbreak{} \(\{E\mathbin{\Vert} \sigma_{z}\}\),\allowbreak{} \(\{E\mathbin{\Vert} S_{3}^{+}\}\),\allowbreak{} \(\{E\mathbin{\Vert} S_{3}^{-}\}\),\allowbreak{} \(\{\Theta\mathbin{\Vert} E\}\),\allowbreak{} \(\{\Theta\mathbin{\Vert} C_{3}^{+}\}\),\allowbreak{} \(\{\Theta\mathbin{\Vert} C_{3}^{-}\}\),\allowbreak{} \(\{\Theta\mathbin{\Vert} \sigma_{z}\}\),\allowbreak{} \(\{\Theta\mathbin{\Vert} S_{3}^{+}\}\),\allowbreak{} \(\{\Theta\mathbin{\Vert} S_{3}^{-}\}\),\allowbreak{} \(\{C_{2\perp}\Theta\mathbin{\Vert} \sigma_{v3}\}\),\allowbreak{} \(\{C_{2\perp}\Theta\mathbin{\Vert} \sigma_{y}\}\),\allowbreak{} \(\{C_{2\perp}\Theta\mathbin{\Vert} \sigma_{v2}\}\),\allowbreak{} \(\{C_{2\perp}\Theta\mathbin{\Vert} C_{23}^{'}\}\),\allowbreak{} \(\{C_{2\perp}\Theta\mathbin{\Vert} C_{2x}\}\),\allowbreak{} \(\{C_{2\perp}\Theta\mathbin{\Vert} C_{22}^{'}\}\),\allowbreak{} \(\{C_{2\perp}\mathbin{\Vert} \sigma_{v3}\}\),\allowbreak{} \(\{C_{2\perp}\mathbin{\Vert} \sigma_{y}\}\),\allowbreak{} \(\{C_{2\perp}\mathbin{\Vert} \sigma_{v2}\}\),\allowbreak{} \(\{C_{2\perp}\mathbin{\Vert} C_{23}^{'}\}\),\allowbreak{} \(\{C_{2\perp}\mathbin{\Vert} C_{2x}\}\),\allowbreak{} \(\{C_{2\perp}\mathbin{\Vert} C_{22}^{'}\}\)\(\bigr\}\)}{
  \MOOJointRow{\{E\mathbin{\Vert} E\}}{(0,0,1)}{0}{0}{(0,0,0)}{(0,0,0)}
  \MOOJointRow{\{E\mathbin{\Vert} \sigma_{v3}\}}{(0,0,-1)}{0}{0}{(0,0,0)}{(0,0,0)}
}
\MOOJointClass{6}{b}{\(G_{b}=\bigl\{\)\(\{E\mathbin{\Vert} E\}\),\allowbreak{} \(\{E\mathbin{\Vert} C_{23}^{'}\}\),\allowbreak{} \(\{\Theta\mathbin{\Vert} E\}\),\allowbreak{} \(\{\Theta\mathbin{\Vert} C_{23}^{'}\}\),\allowbreak{} \(\{C_{2\perp}\Theta\mathbin{\Vert} \sigma_{z}\}\),\allowbreak{} \(\{C_{2\perp}\Theta\mathbin{\Vert} \sigma_{v3}\}\),\allowbreak{} \(\{C_{2\perp}\mathbin{\Vert} \sigma_{z}\}\),\allowbreak{} \(\{C_{2\perp}\mathbin{\Vert} \sigma_{v3}\}\)\(\bigr\}\)}{
  \MOOJointRow{\{E\mathbin{\Vert} E\}}{(1,\sqrt{3},0)}{0}{0}{(\frac{P_{1}}{\sqrt{3}},P_{1},0)}{(0,0,0)}
  \MOOJointRow{\{E\mathbin{\Vert} C_{3}^{+}\}}{(-2,0,0)}{0}{0}{(\frac{-2 P_{1}}{\sqrt{3}},0,0)}{(0,0,0)}
  \MOOJointRow{\{E\mathbin{\Vert} C_{3}^{-}\}}{(1,-\sqrt{3},0)}{0}{0}{(\frac{P_{1}}{\sqrt{3}},-P_{1},0)}{(0,0,0)}
  \MOOJointRow{\{E\mathbin{\Vert} \sigma_{z}\}}{(-1,-\sqrt{3},0)}{0}{0}{(\frac{P_{1}}{\sqrt{3}},P_{1},0)}{(0,0,0)}
  \MOOJointRow{\{E\mathbin{\Vert} S_{3}^{+}\}}{(2,0,0)}{0}{0}{(\frac{-2 P_{1}}{\sqrt{3}},0,0)}{(0,0,0)}
  \MOOJointRow{\{E\mathbin{\Vert} S_{3}^{-}\}}{(-1,\sqrt{3},0)}{0}{0}{(\frac{P_{1}}{\sqrt{3}},-P_{1},0)}{(0,0,0)}
}
\MOOJointClass{6}{c}{\(G_{c}=\bigl\{\)\(\{E\mathbin{\Vert} E\}\),\allowbreak{} \(\{E\mathbin{\Vert} \sigma_{v3}\}\),\allowbreak{} \(\{\Theta\mathbin{\Vert} E\}\),\allowbreak{} \(\{\Theta\mathbin{\Vert} \sigma_{v3}\}\),\allowbreak{} \(\{C_{2\perp}\Theta\mathbin{\Vert} \sigma_{z}\}\),\allowbreak{} \(\{C_{2\perp}\Theta\mathbin{\Vert} C_{23}^{'}\}\),\allowbreak{} \(\{C_{2\perp}\mathbin{\Vert} \sigma_{z}\}\),\allowbreak{} \(\{C_{2\perp}\mathbin{\Vert} C_{23}^{'}\}\)\(\bigr\}\)}{
  \MOOJointRow{\{E\mathbin{\Vert} E\}}{(\sqrt{3},-1,0)}{0}{0}{(\frac{P_{1}}{\sqrt{3}},P_{1},0)}{(0,0,0)}
  \MOOJointRow{\{E\mathbin{\Vert} C_{3}^{+}\}}{(0,2,0)}{0}{0}{(\frac{-2 P_{1}}{\sqrt{3}},0,0)}{(0,0,0)}
  \MOOJointRow{\{E\mathbin{\Vert} C_{3}^{-}\}}{(-\sqrt{3},-1,0)}{0}{0}{(\frac{P_{1}}{\sqrt{3}},-P_{1},0)}{(0,0,0)}
  \MOOJointRow{\{E\mathbin{\Vert} \sigma_{z}\}}{(-\sqrt{3},1,0)}{0}{0}{(\frac{P_{1}}{\sqrt{3}},P_{1},0)}{(0,0,0)}
  \MOOJointRow{\{E\mathbin{\Vert} S_{3}^{+}\}}{(0,-2,0)}{0}{0}{(\frac{-2 P_{1}}{\sqrt{3}},0,0)}{(0,0,0)}
  \MOOJointRow{\{E\mathbin{\Vert} S_{3}^{-}\}}{(\sqrt{3},1,0)}{0}{0}{(\frac{P_{1}}{\sqrt{3}},-P_{1},0)}{(0,0,0)}
}
\MOOJointClass{12}{d}{\(G_{d}=\bigl\{\)\(\{E\mathbin{\Vert} E\}\),\allowbreak{} \(\{\Theta\mathbin{\Vert} E\}\),\allowbreak{} \(\{C_{2\perp}\Theta\mathbin{\Vert} C_{23}^{'}\}\),\allowbreak{} \(\{C_{2\perp}\mathbin{\Vert} C_{23}^{'}\}\)\(\bigr\}\)}{
  \MOOJointRow{\{E\mathbin{\Vert} E\}}{(\sqrt{3} n_{x},-n_{x},n_{z})}{A}{0}{(\frac{P_{1}}{\sqrt{3}},P_{1},0)}{(0,0,0)}
  \MOOJointRow{\{E\mathbin{\Vert} C_{3}^{+}\}}{(0,2 n_{x},n_{z})}{A}{0}{(\frac{-2 P_{1}}{\sqrt{3}},0,0)}{(0,0,0)}
  \MOOJointRow{\{E\mathbin{\Vert} C_{3}^{-}\}}{(-\sqrt{3} n_{x},-n_{x},n_{z})}{A}{0}{(\frac{P_{1}}{\sqrt{3}},-P_{1},0)}{(0,0,0)}
  \MOOJointRow{\{E\mathbin{\Vert} \sigma_{z}\}}{(-\sqrt{3} n_{x},n_{x},n_{z})}{-A}{0}{(\frac{P_{1}}{\sqrt{3}},P_{1},0)}{(0,0,0)}
  \MOOJointRow{\{E\mathbin{\Vert} S_{3}^{+}\}}{(0,-2 n_{x},n_{z})}{-A}{0}{(\frac{-2 P_{1}}{\sqrt{3}},0,0)}{(0,0,0)}
  \MOOJointRow{\{E\mathbin{\Vert} S_{3}^{-}\}}{(\sqrt{3} n_{x},n_{x},n_{z})}{-A}{0}{(\frac{P_{1}}{\sqrt{3}},-P_{1},0)}{(0,0,0)}
  \MOOJointRow{\{E\mathbin{\Vert} \sigma_{v3}\}}{(\sqrt{3} n_{x},-n_{x},-n_{z})}{-A}{0}{(\frac{P_{1}}{\sqrt{3}},P_{1},0)}{(0,0,0)}
  \MOOJointRow{\{E\mathbin{\Vert} \sigma_{y}\}}{(-\sqrt{3} n_{x},-n_{x},-n_{z})}{-A}{0}{(\frac{P_{1}}{\sqrt{3}},-P_{1},0)}{(0,0,0)}
  \MOOJointRow{\{E\mathbin{\Vert} \sigma_{v2}\}}{(0,2 n_{x},-n_{z})}{-A}{0}{(\frac{-2 P_{1}}{\sqrt{3}},0,0)}{(0,0,0)}
  \MOOJointRow{\{E\mathbin{\Vert} C_{23}^{'}\}}{(-\sqrt{3} n_{x},n_{x},-n_{z})}{A}{0}{(\frac{P_{1}}{\sqrt{3}},P_{1},0)}{(0,0,0)}
  \MOOJointRow{\{E\mathbin{\Vert} C_{2x}\}}{(\sqrt{3} n_{x},n_{x},-n_{z})}{A}{0}{(\frac{P_{1}}{\sqrt{3}},-P_{1},0)}{(0,0,0)}
  \MOOJointRow{\{E\mathbin{\Vert} C_{22}^{'}\}}{(0,-2 n_{x},-n_{z})}{A}{0}{(\frac{-2 P_{1}}{\sqrt{3}},0,0)}{(0,0,0)}
}
\MOOJointClass{12}{e}{\(G_{e}=\bigl\{\)\(\{E\mathbin{\Vert} E\}\),\allowbreak{} \(\{\Theta\mathbin{\Vert} E\}\),\allowbreak{} \(\{C_{2\perp}\Theta\mathbin{\Vert} \sigma_{z}\}\),\allowbreak{} \(\{C_{2\perp}\mathbin{\Vert} \sigma_{z}\}\)\(\bigr\}\)}{
  \MOOJointRow{\{E\mathbin{\Vert} E\}}{(n_{x},n_{y},0)}{0}{0}{(P_{2},P_{1},0)}{(0,0,0)}
  \MOOJointRow{\{E\mathbin{\Vert} C_{3}^{+}\}}{(\frac{-n_{x}-\sqrt{3} n_{y}}{2},\frac{\sqrt{3} n_{x}-n_{y}}{2},0)}{0}{0}{(\frac{-\sqrt{3} P_{1}-P_{2}}{2},\frac{-P_{1}+\sqrt{3} P_{2}}{2},0)}{(0,0,0)}
  \MOOJointRow{\{E\mathbin{\Vert} C_{3}^{-}\}}{(\frac{-n_{x}+\sqrt{3} n_{y}}{2},\frac{-\sqrt{3} n_{x}-n_{y}}{2},0)}{0}{0}{(\frac{\sqrt{3} P_{1}-P_{2}}{2},\frac{-P_{1}-\sqrt{3} P_{2}}{2},0)}{(0,0,0)}
  \MOOJointRow{\{E\mathbin{\Vert} \sigma_{z}\}}{(-n_{x},-n_{y},0)}{0}{0}{(P_{2},P_{1},0)}{(0,0,0)}
  \MOOJointRow{\{E\mathbin{\Vert} S_{3}^{+}\}}{(\frac{n_{x}+\sqrt{3} n_{y}}{2},\frac{-\sqrt{3} n_{x}+n_{y}}{2},0)}{0}{0}{(\frac{-\sqrt{3} P_{1}-P_{2}}{2},\frac{-P_{1}+\sqrt{3} P_{2}}{2},0)}{(0,0,0)}
  \MOOJointRow{\{E\mathbin{\Vert} S_{3}^{-}\}}{(\frac{n_{x}-\sqrt{3} n_{y}}{2},\frac{\sqrt{3} n_{x}+n_{y}}{2},0)}{0}{0}{(\frac{\sqrt{3} P_{1}-P_{2}}{2},\frac{-P_{1}-\sqrt{3} P_{2}}{2},0)}{(0,0,0)}
  \MOOJointRow{\{E\mathbin{\Vert} \sigma_{v3}\}}{(\frac{n_{x}-\sqrt{3} n_{y}}{2},\frac{-\sqrt{3} n_{x}-n_{y}}{2},0)}{0}{0}{(\frac{\sqrt{3} P_{1}-P_{2}}{2},\frac{P_{1}+\sqrt{3} P_{2}}{2},0)}{(0,0,0)}
  \MOOJointRow{\{E\mathbin{\Vert} \sigma_{y}\}}{(-n_{x},n_{y},0)}{0}{0}{(P_{2},-P_{1},0)}{(0,0,0)}
  \MOOJointRow{\{E\mathbin{\Vert} \sigma_{v2}\}}{(\frac{n_{x}+\sqrt{3} n_{y}}{2},\frac{\sqrt{3} n_{x}-n_{y}}{2},0)}{0}{0}{(\frac{-\sqrt{3} P_{1}-P_{2}}{2},\frac{P_{1}-\sqrt{3} P_{2}}{2},0)}{(0,0,0)}
  \MOOJointRow{\{E\mathbin{\Vert} C_{23}^{'}\}}{(\frac{-n_{x}+\sqrt{3} n_{y}}{2},\frac{\sqrt{3} n_{x}+n_{y}}{2},0)}{0}{0}{(\frac{\sqrt{3} P_{1}-P_{2}}{2},\frac{P_{1}+\sqrt{3} P_{2}}{2},0)}{(0,0,0)}
  \MOOJointRow{\{E\mathbin{\Vert} C_{2x}\}}{(n_{x},-n_{y},0)}{0}{0}{(P_{2},-P_{1},0)}{(0,0,0)}
  \MOOJointRow{\{E\mathbin{\Vert} C_{22}^{'}\}}{(\frac{-n_{x}-\sqrt{3} n_{y}}{2},\frac{-\sqrt{3} n_{x}+n_{y}}{2},0)}{0}{0}{(\frac{-\sqrt{3} P_{1}-P_{2}}{2},\frac{P_{1}-\sqrt{3} P_{2}}{2},0)}{(0,0,0)}
}
\MOOJointClass{12}{f}{\(G_{f}=\bigl\{\)\(\{E\mathbin{\Vert} E\}\),\allowbreak{} \(\{\Theta\mathbin{\Vert} E\}\),\allowbreak{} \(\{C_{2\perp}\Theta\mathbin{\Vert} \sigma_{v3}\}\),\allowbreak{} \(\{C_{2\perp}\mathbin{\Vert} \sigma_{v3}\}\)\(\bigr\}\)}{
  \MOOJointRow{\{E\mathbin{\Vert} E\}}{(n_{x},\sqrt{3} n_{x},n_{z})}{0}{0}{(\frac{P_{2}}{\sqrt{3}},P_{2},P_{1})}{(0,0,0)}
  \MOOJointRow{\{E\mathbin{\Vert} C_{3}^{+}\}}{(-2 n_{x},0,n_{z})}{0}{0}{(\frac{-2 P_{2}}{\sqrt{3}},0,P_{1})}{(0,0,0)}
  \MOOJointRow{\{E\mathbin{\Vert} C_{3}^{-}\}}{(n_{x},-\sqrt{3} n_{x},n_{z})}{0}{0}{(\frac{P_{2}}{\sqrt{3}},-P_{2},P_{1})}{(0,0,0)}
  \MOOJointRow{\{E\mathbin{\Vert} \sigma_{z}\}}{(-n_{x},-\sqrt{3} n_{x},n_{z})}{0}{0}{(\frac{P_{2}}{\sqrt{3}},P_{2},-P_{1})}{(0,0,0)}
  \MOOJointRow{\{E\mathbin{\Vert} S_{3}^{+}\}}{(2 n_{x},0,n_{z})}{0}{0}{(\frac{-2 P_{2}}{\sqrt{3}},0,-P_{1})}{(0,0,0)}
  \MOOJointRow{\{E\mathbin{\Vert} S_{3}^{-}\}}{(-n_{x},\sqrt{3} n_{x},n_{z})}{0}{0}{(\frac{P_{2}}{\sqrt{3}},-P_{2},-P_{1})}{(0,0,0)}
  \MOOJointRow{\{E\mathbin{\Vert} \sigma_{v3}\}}{(-n_{x},-\sqrt{3} n_{x},-n_{z})}{0}{0}{(\frac{P_{2}}{\sqrt{3}},P_{2},P_{1})}{(0,0,0)}
  \MOOJointRow{\{E\mathbin{\Vert} \sigma_{y}\}}{(-n_{x},\sqrt{3} n_{x},-n_{z})}{0}{0}{(\frac{P_{2}}{\sqrt{3}},-P_{2},P_{1})}{(0,0,0)}
  \MOOJointRow{\{E\mathbin{\Vert} \sigma_{v2}\}}{(2 n_{x},0,-n_{z})}{0}{0}{(\frac{-2 P_{2}}{\sqrt{3}},0,P_{1})}{(0,0,0)}
  \MOOJointRow{\{E\mathbin{\Vert} C_{23}^{'}\}}{(n_{x},\sqrt{3} n_{x},-n_{z})}{0}{0}{(\frac{P_{2}}{\sqrt{3}},P_{2},-P_{1})}{(0,0,0)}
  \MOOJointRow{\{E\mathbin{\Vert} C_{2x}\}}{(n_{x},-\sqrt{3} n_{x},-n_{z})}{0}{0}{(\frac{P_{2}}{\sqrt{3}},-P_{2},-P_{1})}{(0,0,0)}
  \MOOJointRow{\{E\mathbin{\Vert} C_{22}^{'}\}}{(-2 n_{x},0,-n_{z})}{0}{0}{(\frac{-2 P_{2}}{\sqrt{3}},0,-P_{1})}{(0,0,0)}
}
\MOOJointClass{24}{g}{\(G_{g}=\bigl\{\)\(\{E\mathbin{\Vert} E\}\),\allowbreak{} \(\{\Theta\mathbin{\Vert} E\}\)\(\bigr\}\)}{
  \MOOJointRow{\{E\mathbin{\Vert} E\}}{(n_{x},n_{y},n_{z})}{A}{0}{(P_{3},P_{2},P_{1})}{(0,0,0)}
  \MOOJointRow{\{E\mathbin{\Vert} C_{3}^{+}\}}{(\frac{-n_{x}-\sqrt{3} n_{y}}{2},\frac{\sqrt{3} n_{x}-n_{y}}{2},n_{z})}{A}{0}{(\frac{-\sqrt{3} P_{2}-P_{3}}{2},\frac{-P_{2}+\sqrt{3} P_{3}}{2},P_{1})}{(0,0,0)}
  \MOOJointRow{\{E\mathbin{\Vert} C_{3}^{-}\}}{(\frac{-n_{x}+\sqrt{3} n_{y}}{2},\frac{-\sqrt{3} n_{x}-n_{y}}{2},n_{z})}{A}{0}{(\frac{\sqrt{3} P_{2}-P_{3}}{2},\frac{-P_{2}-\sqrt{3} P_{3}}{2},P_{1})}{(0,0,0)}
  \MOOJointRow{\{E\mathbin{\Vert} \sigma_{z}\}}{(-n_{x},-n_{y},n_{z})}{-A}{0}{(P_{3},P_{2},-P_{1})}{(0,0,0)}
  \MOOJointRow{\{E\mathbin{\Vert} S_{3}^{+}\}}{(\frac{n_{x}+\sqrt{3} n_{y}}{2},\frac{-\sqrt{3} n_{x}+n_{y}}{2},n_{z})}{-A}{0}{(\frac{-\sqrt{3} P_{2}-P_{3}}{2},\frac{-P_{2}+\sqrt{3} P_{3}}{2},-P_{1})}{(0,0,0)}
  \MOOJointRow{\{E\mathbin{\Vert} S_{3}^{-}\}}{(\frac{n_{x}-\sqrt{3} n_{y}}{2},\frac{\sqrt{3} n_{x}+n_{y}}{2},n_{z})}{-A}{0}{(\frac{\sqrt{3} P_{2}-P_{3}}{2},\frac{-P_{2}-\sqrt{3} P_{3}}{2},-P_{1})}{(0,0,0)}
  \MOOJointRow{\{E\mathbin{\Vert} \sigma_{v3}\}}{(\frac{n_{x}-\sqrt{3} n_{y}}{2},\frac{-\sqrt{3} n_{x}-n_{y}}{2},-n_{z})}{-A}{0}{(\frac{\sqrt{3} P_{2}-P_{3}}{2},\frac{P_{2}+\sqrt{3} P_{3}}{2},P_{1})}{(0,0,0)}
  \MOOJointRow{\{E\mathbin{\Vert} \sigma_{y}\}}{(-n_{x},n_{y},-n_{z})}{-A}{0}{(P_{3},-P_{2},P_{1})}{(0,0,0)}
  \MOOJointRow{\{E\mathbin{\Vert} \sigma_{v2}\}}{(\frac{n_{x}+\sqrt{3} n_{y}}{2},\frac{\sqrt{3} n_{x}-n_{y}}{2},-n_{z})}{-A}{0}{(\frac{-\sqrt{3} P_{2}-P_{3}}{2},\frac{P_{2}-\sqrt{3} P_{3}}{2},P_{1})}{(0,0,0)}
  \MOOJointRow{\{E\mathbin{\Vert} C_{23}^{'}\}}{(\frac{-n_{x}+\sqrt{3} n_{y}}{2},\frac{\sqrt{3} n_{x}+n_{y}}{2},-n_{z})}{A}{0}{(\frac{\sqrt{3} P_{2}-P_{3}}{2},\frac{P_{2}+\sqrt{3} P_{3}}{2},-P_{1})}{(0,0,0)}
  \MOOJointRow{\{E\mathbin{\Vert} C_{2x}\}}{(n_{x},-n_{y},-n_{z})}{A}{0}{(P_{3},-P_{2},-P_{1})}{(0,0,0)}
  \MOOJointRow{\{E\mathbin{\Vert} C_{22}^{'}\}}{(\frac{-n_{x}-\sqrt{3} n_{y}}{2},\frac{-\sqrt{3} n_{x}+n_{y}}{2},-n_{z})}{A}{0}{(\frac{-\sqrt{3} P_{2}-P_{3}}{2},\frac{P_{2}-\sqrt{3} P_{3}}{2},-P_{1})}{(0,0,0)}
  \MOOJointRow{\{C_{2\perp}\Theta\mathbin{\Vert} E\}}{(-n_{x},-n_{y},-n_{z})}{A}{0}{(P_{3},P_{2},P_{1})}{(0,0,0)}
  \MOOJointRow{\{C_{2\perp}\Theta\mathbin{\Vert} C_{3}^{+}\}}{(\frac{n_{x}+\sqrt{3} n_{y}}{2},\frac{-\sqrt{3} n_{x}+n_{y}}{2},-n_{z})}{A}{0}{(\frac{-\sqrt{3} P_{2}-P_{3}}{2},\frac{-P_{2}+\sqrt{3} P_{3}}{2},P_{1})}{(0,0,0)}
  \MOOJointRow{\{C_{2\perp}\Theta\mathbin{\Vert} C_{3}^{-}\}}{(\frac{n_{x}-\sqrt{3} n_{y}}{2},\frac{\sqrt{3} n_{x}+n_{y}}{2},-n_{z})}{A}{0}{(\frac{\sqrt{3} P_{2}-P_{3}}{2},\frac{-P_{2}-\sqrt{3} P_{3}}{2},P_{1})}{(0,0,0)}
  \MOOJointRow{\{C_{2\perp}\Theta\mathbin{\Vert} \sigma_{z}\}}{(n_{x},n_{y},-n_{z})}{-A}{0}{(P_{3},P_{2},-P_{1})}{(0,0,0)}
  \MOOJointRow{\{C_{2\perp}\Theta\mathbin{\Vert} S_{3}^{+}\}}{(\frac{-n_{x}-\sqrt{3} n_{y}}{2},\frac{\sqrt{3} n_{x}-n_{y}}{2},-n_{z})}{-A}{0}{(\frac{-\sqrt{3} P_{2}-P_{3}}{2},\frac{-P_{2}+\sqrt{3} P_{3}}{2},-P_{1})}{(0,0,0)}
  \MOOJointRow{\{C_{2\perp}\Theta\mathbin{\Vert} S_{3}^{-}\}}{(\frac{-n_{x}+\sqrt{3} n_{y}}{2},\frac{-\sqrt{3} n_{x}-n_{y}}{2},-n_{z})}{-A}{0}{(\frac{\sqrt{3} P_{2}-P_{3}}{2},\frac{-P_{2}-\sqrt{3} P_{3}}{2},-P_{1})}{(0,0,0)}
  \MOOJointRow{\{C_{2\perp}\Theta\mathbin{\Vert} \sigma_{v3}\}}{(\frac{-n_{x}+\sqrt{3} n_{y}}{2},\frac{\sqrt{3} n_{x}+n_{y}}{2},n_{z})}{-A}{0}{(\frac{\sqrt{3} P_{2}-P_{3}}{2},\frac{P_{2}+\sqrt{3} P_{3}}{2},P_{1})}{(0,0,0)}
  \MOOJointRow{\{C_{2\perp}\Theta\mathbin{\Vert} \sigma_{y}\}}{(n_{x},-n_{y},n_{z})}{-A}{0}{(P_{3},-P_{2},P_{1})}{(0,0,0)}
  \MOOJointRow{\{C_{2\perp}\Theta\mathbin{\Vert} \sigma_{v2}\}}{(\frac{-n_{x}-\sqrt{3} n_{y}}{2},\frac{-\sqrt{3} n_{x}+n_{y}}{2},n_{z})}{-A}{0}{(\frac{-\sqrt{3} P_{2}-P_{3}}{2},\frac{P_{2}-\sqrt{3} P_{3}}{2},P_{1})}{(0,0,0)}
  \MOOJointRow{\{C_{2\perp}\Theta\mathbin{\Vert} C_{23}^{'}\}}{(\frac{n_{x}-\sqrt{3} n_{y}}{2},\frac{-\sqrt{3} n_{x}-n_{y}}{2},n_{z})}{A}{0}{(\frac{\sqrt{3} P_{2}-P_{3}}{2},\frac{P_{2}+\sqrt{3} P_{3}}{2},-P_{1})}{(0,0,0)}
  \MOOJointRow{\{C_{2\perp}\Theta\mathbin{\Vert} C_{2x}\}}{(-n_{x},n_{y},n_{z})}{A}{0}{(P_{3},-P_{2},-P_{1})}{(0,0,0)}
  \MOOJointRow{\{C_{2\perp}\Theta\mathbin{\Vert} C_{22}^{'}\}}{(\frac{n_{x}+\sqrt{3} n_{y}}{2},\frac{\sqrt{3} n_{x}-n_{y}}{2},n_{z})}{A}{0}{(\frac{-\sqrt{3} P_{2}-P_{3}}{2},\frac{P_{2}-\sqrt{3} P_{3}}{2},-P_{1})}{(0,0,0)}
}
\MOOJointEndTable

\MOOJointTable{Wyckoff MOOs and tensorial forms for \mbox{\texttt{189.1.1.1.L}}, \mbox{\texttt{190.1.1.1.L}}}{tab:magnetic-orientation-145,tab:moo-responses-145}
\MOOJointClass{2}{a}{\(G_{a}=\bigl\{\)\(\{E\mathbin{\Vert} E\}\),\allowbreak{} \(\{E\mathbin{\Vert} C_{3}^{+}\}\),\allowbreak{} \(\{E\mathbin{\Vert} C_{3}^{-}\}\),\allowbreak{} \(\{E\mathbin{\Vert} \sigma_{z}\}\),\allowbreak{} \(\{E\mathbin{\Vert} S_{3}^{+}\}\),\allowbreak{} \(\{E\mathbin{\Vert} S_{3}^{-}\}\),\allowbreak{} \(\{C_{2\perp}\Theta\mathbin{\Vert} C_{23}^{''}\}\),\allowbreak{} \(\{C_{2\perp}\Theta\mathbin{\Vert} C_{2y}\}\),\allowbreak{} \(\{C_{2\perp}\Theta\mathbin{\Vert} C_{22}^{''}\}\),\allowbreak{} \(\{C_{2\perp}\Theta\mathbin{\Vert} \sigma_{d3}\}\),\allowbreak{} \(\{C_{2\perp}\Theta\mathbin{\Vert} \sigma_{x}\}\),\allowbreak{} \(\{C_{2\perp}\Theta\mathbin{\Vert} \sigma_{d2}\}\)\(\bigr\}\)}{
  \MOOJointRow{\{E\mathbin{\Vert} E\}}{(0,0,1)}{0}{0}{(0,0,0)}{(0,0,M_{1})}
  \MOOJointRow{\{E\mathbin{\Vert} C_{23}^{''}\}}{(0,0,-1)}{0}{0}{(0,0,0)}{(0,0,-M_{1})}
}
\MOOJointClass{6}{b}{\(G_{b}=\bigl\{\)\(\{E\mathbin{\Vert} E\}\),\allowbreak{} \(\{E\mathbin{\Vert} C_{23}^{''}\}\),\allowbreak{} \(\{C_{2\perp}\Theta\mathbin{\Vert} \sigma_{z}\}\),\allowbreak{} \(\{C_{2\perp}\Theta\mathbin{\Vert} \sigma_{d3}\}\)\(\bigr\}\)}{
  \MOOJointRow{\{E\mathbin{\Vert} E\}}{(\sqrt{3},-1,0)}{0}{B}{(-\sqrt{3} P_{1},P_{1},0)}{(-\sqrt{3} M_{1},M_{1},0)}
  \MOOJointRow{\{E\mathbin{\Vert} C_{3}^{+}\}}{(0,2,0)}{0}{B}{(0,-2 P_{1},0)}{(0,-2 M_{1},0)}
  \MOOJointRow{\{E\mathbin{\Vert} C_{3}^{-}\}}{(-\sqrt{3},-1,0)}{0}{B}{(\sqrt{3} P_{1},P_{1},0)}{(\sqrt{3} M_{1},M_{1},0)}
  \MOOJointRow{\{E\mathbin{\Vert} \sigma_{z}\}}{(-\sqrt{3},1,0)}{0}{-B}{(-\sqrt{3} P_{1},P_{1},0)}{(\sqrt{3} M_{1},-M_{1},0)}
  \MOOJointRow{\{E\mathbin{\Vert} S_{3}^{+}\}}{(0,-2,0)}{0}{-B}{(0,-2 P_{1},0)}{(0,2 M_{1},0)}
  \MOOJointRow{\{E\mathbin{\Vert} S_{3}^{-}\}}{(\sqrt{3},1,0)}{0}{-B}{(\sqrt{3} P_{1},P_{1},0)}{(-\sqrt{3} M_{1},-M_{1},0)}
}
\MOOJointClass{6}{c}{\(G_{c}=\bigl\{\)\(\{E\mathbin{\Vert} E\}\),\allowbreak{} \(\{E\mathbin{\Vert} \sigma_{d3}\}\),\allowbreak{} \(\{C_{2\perp}\Theta\mathbin{\Vert} \sigma_{z}\}\),\allowbreak{} \(\{C_{2\perp}\Theta\mathbin{\Vert} C_{23}^{''}\}\)\(\bigr\}\)}{
  \MOOJointRow{\{E\mathbin{\Vert} E\}}{(1,\sqrt{3},0)}{0}{0}{(-\sqrt{3} P_{1},P_{1},0)}{(\frac{M_{1}}{\sqrt{3}},M_{1},0)}
  \MOOJointRow{\{E\mathbin{\Vert} C_{3}^{+}\}}{(-2,0,0)}{0}{0}{(0,-2 P_{1},0)}{(\frac{-2 M_{1}}{\sqrt{3}},0,0)}
  \MOOJointRow{\{E\mathbin{\Vert} C_{3}^{-}\}}{(1,-\sqrt{3},0)}{0}{0}{(\sqrt{3} P_{1},P_{1},0)}{(\frac{M_{1}}{\sqrt{3}},-M_{1},0)}
  \MOOJointRow{\{E\mathbin{\Vert} \sigma_{z}\}}{(-1,-\sqrt{3},0)}{0}{0}{(-\sqrt{3} P_{1},P_{1},0)}{(-\frac{M_{1}}{\sqrt{3}},-M_{1},0)}
  \MOOJointRow{\{E\mathbin{\Vert} S_{3}^{+}\}}{(2,0,0)}{0}{0}{(0,-2 P_{1},0)}{(\frac{2 M_{1}}{\sqrt{3}},0,0)}
  \MOOJointRow{\{E\mathbin{\Vert} S_{3}^{-}\}}{(-1,\sqrt{3},0)}{0}{0}{(\sqrt{3} P_{1},P_{1},0)}{(-\frac{M_{1}}{\sqrt{3}},M_{1},0)}
}
\MOOJointClass{12}{d}{\(G_{d}=\bigl\{\)\(\{E\mathbin{\Vert} E\}\),\allowbreak{} \(\{C_{2\perp}\Theta\mathbin{\Vert} C_{23}^{''}\}\)\(\bigr\}\)}{
  \MOOJointRow{\{E\mathbin{\Vert} E\}}{(n_{x},\sqrt{3} n_{x},n_{z})}{A}{0}{(-\sqrt{3} P_{1},P_{1},0)}{(\frac{M_{2}}{\sqrt{3}},M_{2},M_{1})}
  \MOOJointRow{\{E\mathbin{\Vert} C_{3}^{+}\}}{(-2 n_{x},0,n_{z})}{A}{0}{(0,-2 P_{1},0)}{(\frac{-2 M_{2}}{\sqrt{3}},0,M_{1})}
  \MOOJointRow{\{E\mathbin{\Vert} C_{3}^{-}\}}{(n_{x},-\sqrt{3} n_{x},n_{z})}{A}{0}{(\sqrt{3} P_{1},P_{1},0)}{(\frac{M_{2}}{\sqrt{3}},-M_{2},M_{1})}
  \MOOJointRow{\{E\mathbin{\Vert} \sigma_{z}\}}{(-n_{x},-\sqrt{3} n_{x},n_{z})}{-A}{0}{(-\sqrt{3} P_{1},P_{1},0)}{(-\frac{M_{2}}{\sqrt{3}},-M_{2},M_{1})}
  \MOOJointRow{\{E\mathbin{\Vert} S_{3}^{+}\}}{(2 n_{x},0,n_{z})}{-A}{0}{(0,-2 P_{1},0)}{(\frac{2 M_{2}}{\sqrt{3}},0,M_{1})}
  \MOOJointRow{\{E\mathbin{\Vert} S_{3}^{-}\}}{(-n_{x},\sqrt{3} n_{x},n_{z})}{-A}{0}{(\sqrt{3} P_{1},P_{1},0)}{(-\frac{M_{2}}{\sqrt{3}},M_{2},M_{1})}
  \MOOJointRow{\{E\mathbin{\Vert} C_{23}^{''}\}}{(-n_{x},-\sqrt{3} n_{x},-n_{z})}{A}{0}{(-\sqrt{3} P_{1},P_{1},0)}{(-\frac{M_{2}}{\sqrt{3}},-M_{2},-M_{1})}
  \MOOJointRow{\{E\mathbin{\Vert} C_{2y}\}}{(-n_{x},\sqrt{3} n_{x},-n_{z})}{A}{0}{(\sqrt{3} P_{1},P_{1},0)}{(-\frac{M_{2}}{\sqrt{3}},M_{2},-M_{1})}
  \MOOJointRow{\{E\mathbin{\Vert} C_{22}^{''}\}}{(2 n_{x},0,-n_{z})}{A}{0}{(0,-2 P_{1},0)}{(\frac{2 M_{2}}{\sqrt{3}},0,-M_{1})}
  \MOOJointRow{\{E\mathbin{\Vert} \sigma_{d3}\}}{(n_{x},\sqrt{3} n_{x},-n_{z})}{-A}{0}{(-\sqrt{3} P_{1},P_{1},0)}{(\frac{M_{2}}{\sqrt{3}},M_{2},-M_{1})}
  \MOOJointRow{\{E\mathbin{\Vert} \sigma_{x}\}}{(n_{x},-\sqrt{3} n_{x},-n_{z})}{-A}{0}{(\sqrt{3} P_{1},P_{1},0)}{(\frac{M_{2}}{\sqrt{3}},-M_{2},-M_{1})}
  \MOOJointRow{\{E\mathbin{\Vert} \sigma_{d2}\}}{(-2 n_{x},0,-n_{z})}{-A}{0}{(0,-2 P_{1},0)}{(\frac{-2 M_{2}}{\sqrt{3}},0,-M_{1})}
}
\MOOJointClass{12}{e}{\(G_{e}=\bigl\{\)\(\{E\mathbin{\Vert} E\}\),\allowbreak{} \(\{C_{2\perp}\Theta\mathbin{\Vert} \sigma_{z}\}\)\(\bigr\}\)}{
  \MOOJointRow{\{E\mathbin{\Vert} E\}}{(n_{x},n_{y},0)}{0}{B}{(P_{2},P_{1},0)}{(M_{2},M_{1},0)}
  \MOOJointRow{\{E\mathbin{\Vert} C_{3}^{+}\}}{(\frac{-n_{x}-\sqrt{3} n_{y}}{2},\frac{\sqrt{3} n_{x}-n_{y}}{2},0)}{0}{B}{(\frac{-\sqrt{3} P_{1}-P_{2}}{2},\frac{-P_{1}+\sqrt{3} P_{2}}{2},0)}{(\frac{-\sqrt{3} M_{1}-M_{2}}{2},\frac{-M_{1}+\sqrt{3} M_{2}}{2},0)}
  \MOOJointRow{\{E\mathbin{\Vert} C_{3}^{-}\}}{(\frac{-n_{x}+\sqrt{3} n_{y}}{2},\frac{-\sqrt{3} n_{x}-n_{y}}{2},0)}{0}{B}{(\frac{\sqrt{3} P_{1}-P_{2}}{2},\frac{-P_{1}-\sqrt{3} P_{2}}{2},0)}{(\frac{\sqrt{3} M_{1}-M_{2}}{2},\frac{-M_{1}-\sqrt{3} M_{2}}{2},0)}
  \MOOJointRow{\{E\mathbin{\Vert} \sigma_{z}\}}{(-n_{x},-n_{y},0)}{0}{-B}{(P_{2},P_{1},0)}{(-M_{2},-M_{1},0)}
  \MOOJointRow{\{E\mathbin{\Vert} S_{3}^{+}\}}{(\frac{n_{x}+\sqrt{3} n_{y}}{2},\frac{-\sqrt{3} n_{x}+n_{y}}{2},0)}{0}{-B}{(\frac{-\sqrt{3} P_{1}-P_{2}}{2},\frac{-P_{1}+\sqrt{3} P_{2}}{2},0)}{(\frac{\sqrt{3} M_{1}+M_{2}}{2},\frac{M_{1}-\sqrt{3} M_{2}}{2},0)}
  \MOOJointRow{\{E\mathbin{\Vert} S_{3}^{-}\}}{(\frac{n_{x}-\sqrt{3} n_{y}}{2},\frac{\sqrt{3} n_{x}+n_{y}}{2},0)}{0}{-B}{(\frac{\sqrt{3} P_{1}-P_{2}}{2},\frac{-P_{1}-\sqrt{3} P_{2}}{2},0)}{(\frac{-\sqrt{3} M_{1}+M_{2}}{2},\frac{M_{1}+\sqrt{3} M_{2}}{2},0)}
  \MOOJointRow{\{E\mathbin{\Vert} C_{23}^{''}\}}{(\frac{n_{x}-\sqrt{3} n_{y}}{2},\frac{-\sqrt{3} n_{x}-n_{y}}{2},0)}{0}{B}{(\frac{-\sqrt{3} P_{1}+P_{2}}{2},\frac{-P_{1}-\sqrt{3} P_{2}}{2},0)}{(\frac{-\sqrt{3} M_{1}+M_{2}}{2},\frac{-M_{1}-\sqrt{3} M_{2}}{2},0)}
  \MOOJointRow{\{E\mathbin{\Vert} C_{2y}\}}{(-n_{x},n_{y},0)}{0}{B}{(-P_{2},P_{1},0)}{(-M_{2},M_{1},0)}
  \MOOJointRow{\{E\mathbin{\Vert} C_{22}^{''}\}}{(\frac{n_{x}+\sqrt{3} n_{y}}{2},\frac{\sqrt{3} n_{x}-n_{y}}{2},0)}{0}{B}{(\frac{\sqrt{3} P_{1}+P_{2}}{2},\frac{-P_{1}+\sqrt{3} P_{2}}{2},0)}{(\frac{\sqrt{3} M_{1}+M_{2}}{2},\frac{-M_{1}+\sqrt{3} M_{2}}{2},0)}
  \MOOJointRow{\{E\mathbin{\Vert} \sigma_{d3}\}}{(\frac{-n_{x}+\sqrt{3} n_{y}}{2},\frac{\sqrt{3} n_{x}+n_{y}}{2},0)}{0}{-B}{(\frac{-\sqrt{3} P_{1}+P_{2}}{2},\frac{-P_{1}-\sqrt{3} P_{2}}{2},0)}{(\frac{\sqrt{3} M_{1}-M_{2}}{2},\frac{M_{1}+\sqrt{3} M_{2}}{2},0)}
  \MOOJointRow{\{E\mathbin{\Vert} \sigma_{x}\}}{(n_{x},-n_{y},0)}{0}{-B}{(-P_{2},P_{1},0)}{(M_{2},-M_{1},0)}
  \MOOJointRow{\{E\mathbin{\Vert} \sigma_{d2}\}}{(\frac{-n_{x}-\sqrt{3} n_{y}}{2},\frac{-\sqrt{3} n_{x}+n_{y}}{2},0)}{0}{-B}{(\frac{\sqrt{3} P_{1}+P_{2}}{2},\frac{-P_{1}+\sqrt{3} P_{2}}{2},0)}{(\frac{-\sqrt{3} M_{1}-M_{2}}{2},\frac{M_{1}-\sqrt{3} M_{2}}{2},0)}
}
\MOOJointClass{12}{f}{\(G_{f}=\bigl\{\)\(\{E\mathbin{\Vert} E\}\),\allowbreak{} \(\{C_{2\perp}\Theta\mathbin{\Vert} \sigma_{d3}\}\)\(\bigr\}\)}{
  \MOOJointRow{\{E\mathbin{\Vert} E\}}{(\sqrt{3} n_{x},-n_{x},n_{z})}{0}{B}{(-\sqrt{3} P_{2},P_{2},P_{1})}{(-\sqrt{3} M_{2},M_{2},M_{1})}
  \MOOJointRow{\{E\mathbin{\Vert} C_{3}^{+}\}}{(0,2 n_{x},n_{z})}{0}{B}{(0,-2 P_{2},P_{1})}{(0,-2 M_{2},M_{1})}
  \MOOJointRow{\{E\mathbin{\Vert} C_{3}^{-}\}}{(-\sqrt{3} n_{x},-n_{x},n_{z})}{0}{B}{(\sqrt{3} P_{2},P_{2},P_{1})}{(\sqrt{3} M_{2},M_{2},M_{1})}
  \MOOJointRow{\{E\mathbin{\Vert} \sigma_{z}\}}{(-\sqrt{3} n_{x},n_{x},n_{z})}{0}{-B}{(-\sqrt{3} P_{2},P_{2},-P_{1})}{(\sqrt{3} M_{2},-M_{2},M_{1})}
  \MOOJointRow{\{E\mathbin{\Vert} S_{3}^{+}\}}{(0,-2 n_{x},n_{z})}{0}{-B}{(0,-2 P_{2},-P_{1})}{(0,2 M_{2},M_{1})}
  \MOOJointRow{\{E\mathbin{\Vert} S_{3}^{-}\}}{(\sqrt{3} n_{x},n_{x},n_{z})}{0}{-B}{(\sqrt{3} P_{2},P_{2},-P_{1})}{(-\sqrt{3} M_{2},-M_{2},M_{1})}
  \MOOJointRow{\{E\mathbin{\Vert} C_{23}^{''}\}}{(\sqrt{3} n_{x},-n_{x},-n_{z})}{0}{B}{(-\sqrt{3} P_{2},P_{2},-P_{1})}{(-\sqrt{3} M_{2},M_{2},-M_{1})}
  \MOOJointRow{\{E\mathbin{\Vert} C_{2y}\}}{(-\sqrt{3} n_{x},-n_{x},-n_{z})}{0}{B}{(\sqrt{3} P_{2},P_{2},-P_{1})}{(\sqrt{3} M_{2},M_{2},-M_{1})}
  \MOOJointRow{\{E\mathbin{\Vert} C_{22}^{''}\}}{(0,2 n_{x},-n_{z})}{0}{B}{(0,-2 P_{2},-P_{1})}{(0,-2 M_{2},-M_{1})}
  \MOOJointRow{\{E\mathbin{\Vert} \sigma_{d3}\}}{(-\sqrt{3} n_{x},n_{x},-n_{z})}{0}{-B}{(-\sqrt{3} P_{2},P_{2},P_{1})}{(\sqrt{3} M_{2},-M_{2},-M_{1})}
  \MOOJointRow{\{E\mathbin{\Vert} \sigma_{x}\}}{(\sqrt{3} n_{x},n_{x},-n_{z})}{0}{-B}{(\sqrt{3} P_{2},P_{2},P_{1})}{(-\sqrt{3} M_{2},-M_{2},-M_{1})}
  \MOOJointRow{\{E\mathbin{\Vert} \sigma_{d2}\}}{(0,-2 n_{x},-n_{z})}{0}{-B}{(0,-2 P_{2},P_{1})}{(0,2 M_{2},-M_{1})}
}
\MOOJointClass{24}{g}{\(G_{g}=\bigl\{\)\(\{E\mathbin{\Vert} E\}\)\(\bigr\}\)}{
  \MOOJointRow{\{E\mathbin{\Vert} E\}}{(n_{x},n_{y},n_{z})}{A}{B}{(P_{3},P_{2},P_{1})}{(M_{3},M_{2},M_{1})}
  \MOOJointRow{\{E\mathbin{\Vert} C_{3}^{+}\}}{(\frac{-n_{x}-\sqrt{3} n_{y}}{2},\frac{\sqrt{3} n_{x}-n_{y}}{2},n_{z})}{A}{B}{(\frac{-\sqrt{3} P_{2}-P_{3}}{2},\frac{-P_{2}+\sqrt{3} P_{3}}{2},P_{1})}{(\frac{-\sqrt{3} M_{2}-M_{3}}{2},\frac{-M_{2}+\sqrt{3} M_{3}}{2},M_{1})}
  \MOOJointRow{\{E\mathbin{\Vert} C_{3}^{-}\}}{(\frac{-n_{x}+\sqrt{3} n_{y}}{2},\frac{-\sqrt{3} n_{x}-n_{y}}{2},n_{z})}{A}{B}{(\frac{\sqrt{3} P_{2}-P_{3}}{2},\frac{-P_{2}-\sqrt{3} P_{3}}{2},P_{1})}{(\frac{\sqrt{3} M_{2}-M_{3}}{2},\frac{-M_{2}-\sqrt{3} M_{3}}{2},M_{1})}
  \MOOJointRow{\{E\mathbin{\Vert} \sigma_{z}\}}{(-n_{x},-n_{y},n_{z})}{-A}{-B}{(P_{3},P_{2},-P_{1})}{(-M_{3},-M_{2},M_{1})}
  \MOOJointRow{\{E\mathbin{\Vert} S_{3}^{+}\}}{(\frac{n_{x}+\sqrt{3} n_{y}}{2},\frac{-\sqrt{3} n_{x}+n_{y}}{2},n_{z})}{-A}{-B}{(\frac{-\sqrt{3} P_{2}-P_{3}}{2},\frac{-P_{2}+\sqrt{3} P_{3}}{2},-P_{1})}{(\frac{\sqrt{3} M_{2}+M_{3}}{2},\frac{M_{2}-\sqrt{3} M_{3}}{2},M_{1})}
  \MOOJointRow{\{E\mathbin{\Vert} S_{3}^{-}\}}{(\frac{n_{x}-\sqrt{3} n_{y}}{2},\frac{\sqrt{3} n_{x}+n_{y}}{2},n_{z})}{-A}{-B}{(\frac{\sqrt{3} P_{2}-P_{3}}{2},\frac{-P_{2}-\sqrt{3} P_{3}}{2},-P_{1})}{(\frac{-\sqrt{3} M_{2}+M_{3}}{2},\frac{M_{2}+\sqrt{3} M_{3}}{2},M_{1})}
  \MOOJointRow{\{E\mathbin{\Vert} C_{23}^{''}\}}{(\frac{n_{x}-\sqrt{3} n_{y}}{2},\frac{-\sqrt{3} n_{x}-n_{y}}{2},-n_{z})}{A}{B}{(\frac{-\sqrt{3} P_{2}+P_{3}}{2},\frac{-P_{2}-\sqrt{3} P_{3}}{2},-P_{1})}{(\frac{-\sqrt{3} M_{2}+M_{3}}{2},\frac{-M_{2}-\sqrt{3} M_{3}}{2},-M_{1})}
  \MOOJointRow{\{E\mathbin{\Vert} C_{2y}\}}{(-n_{x},n_{y},-n_{z})}{A}{B}{(-P_{3},P_{2},-P_{1})}{(-M_{3},M_{2},-M_{1})}
  \MOOJointRow{\{E\mathbin{\Vert} C_{22}^{''}\}}{(\frac{n_{x}+\sqrt{3} n_{y}}{2},\frac{\sqrt{3} n_{x}-n_{y}}{2},-n_{z})}{A}{B}{(\frac{\sqrt{3} P_{2}+P_{3}}{2},\frac{-P_{2}+\sqrt{3} P_{3}}{2},-P_{1})}{(\frac{\sqrt{3} M_{2}+M_{3}}{2},\frac{-M_{2}+\sqrt{3} M_{3}}{2},-M_{1})}
  \MOOJointRow{\{E\mathbin{\Vert} \sigma_{d3}\}}{(\frac{-n_{x}+\sqrt{3} n_{y}}{2},\frac{\sqrt{3} n_{x}+n_{y}}{2},-n_{z})}{-A}{-B}{(\frac{-\sqrt{3} P_{2}+P_{3}}{2},\frac{-P_{2}-\sqrt{3} P_{3}}{2},P_{1})}{(\frac{\sqrt{3} M_{2}-M_{3}}{2},\frac{M_{2}+\sqrt{3} M_{3}}{2},-M_{1})}
  \MOOJointRow{\{E\mathbin{\Vert} \sigma_{x}\}}{(n_{x},-n_{y},-n_{z})}{-A}{-B}{(-P_{3},P_{2},P_{1})}{(M_{3},-M_{2},-M_{1})}
  \MOOJointRow{\{E\mathbin{\Vert} \sigma_{d2}\}}{(\frac{-n_{x}-\sqrt{3} n_{y}}{2},\frac{-\sqrt{3} n_{x}+n_{y}}{2},-n_{z})}{-A}{-B}{(\frac{\sqrt{3} P_{2}+P_{3}}{2},\frac{-P_{2}+\sqrt{3} P_{3}}{2},P_{1})}{(\frac{-\sqrt{3} M_{2}-M_{3}}{2},\frac{M_{2}-\sqrt{3} M_{3}}{2},-M_{1})}
  \MOOJointRow{\{C_{2\perp}\Theta\mathbin{\Vert} E\}}{(-n_{x},-n_{y},-n_{z})}{A}{-B}{(P_{3},P_{2},P_{1})}{(-M_{3},-M_{2},-M_{1})}
  \MOOJointRow{\{C_{2\perp}\Theta\mathbin{\Vert} C_{3}^{+}\}}{(\frac{n_{x}+\sqrt{3} n_{y}}{2},\frac{-\sqrt{3} n_{x}+n_{y}}{2},-n_{z})}{A}{-B}{(\frac{-\sqrt{3} P_{2}-P_{3}}{2},\frac{-P_{2}+\sqrt{3} P_{3}}{2},P_{1})}{(\frac{\sqrt{3} M_{2}+M_{3}}{2},\frac{M_{2}-\sqrt{3} M_{3}}{2},-M_{1})}
  \MOOJointRow{\{C_{2\perp}\Theta\mathbin{\Vert} C_{3}^{-}\}}{(\frac{n_{x}-\sqrt{3} n_{y}}{2},\frac{\sqrt{3} n_{x}+n_{y}}{2},-n_{z})}{A}{-B}{(\frac{\sqrt{3} P_{2}-P_{3}}{2},\frac{-P_{2}-\sqrt{3} P_{3}}{2},P_{1})}{(\frac{-\sqrt{3} M_{2}+M_{3}}{2},\frac{M_{2}+\sqrt{3} M_{3}}{2},-M_{1})}
  \MOOJointRow{\{C_{2\perp}\Theta\mathbin{\Vert} \sigma_{z}\}}{(n_{x},n_{y},-n_{z})}{-A}{B}{(P_{3},P_{2},-P_{1})}{(M_{3},M_{2},-M_{1})}
  \MOOJointRow{\{C_{2\perp}\Theta\mathbin{\Vert} S_{3}^{+}\}}{(\frac{-n_{x}-\sqrt{3} n_{y}}{2},\frac{\sqrt{3} n_{x}-n_{y}}{2},-n_{z})}{-A}{B}{(\frac{-\sqrt{3} P_{2}-P_{3}}{2},\frac{-P_{2}+\sqrt{3} P_{3}}{2},-P_{1})}{(\frac{-\sqrt{3} M_{2}-M_{3}}{2},\frac{-M_{2}+\sqrt{3} M_{3}}{2},-M_{1})}
  \MOOJointRow{\{C_{2\perp}\Theta\mathbin{\Vert} S_{3}^{-}\}}{(\frac{-n_{x}+\sqrt{3} n_{y}}{2},\frac{-\sqrt{3} n_{x}-n_{y}}{2},-n_{z})}{-A}{B}{(\frac{\sqrt{3} P_{2}-P_{3}}{2},\frac{-P_{2}-\sqrt{3} P_{3}}{2},-P_{1})}{(\frac{\sqrt{3} M_{2}-M_{3}}{2},\frac{-M_{2}-\sqrt{3} M_{3}}{2},-M_{1})}
  \MOOJointRow{\{C_{2\perp}\Theta\mathbin{\Vert} C_{23}^{''}\}}{(\frac{-n_{x}+\sqrt{3} n_{y}}{2},\frac{\sqrt{3} n_{x}+n_{y}}{2},n_{z})}{A}{-B}{(\frac{-\sqrt{3} P_{2}+P_{3}}{2},\frac{-P_{2}-\sqrt{3} P_{3}}{2},-P_{1})}{(\frac{\sqrt{3} M_{2}-M_{3}}{2},\frac{M_{2}+\sqrt{3} M_{3}}{2},M_{1})}
  \MOOJointRow{\{C_{2\perp}\Theta\mathbin{\Vert} C_{2y}\}}{(n_{x},-n_{y},n_{z})}{A}{-B}{(-P_{3},P_{2},-P_{1})}{(M_{3},-M_{2},M_{1})}
  \MOOJointRow{\{C_{2\perp}\Theta\mathbin{\Vert} C_{22}^{''}\}}{(\frac{-n_{x}-\sqrt{3} n_{y}}{2},\frac{-\sqrt{3} n_{x}+n_{y}}{2},n_{z})}{A}{-B}{(\frac{\sqrt{3} P_{2}+P_{3}}{2},\frac{-P_{2}+\sqrt{3} P_{3}}{2},-P_{1})}{(\frac{-\sqrt{3} M_{2}-M_{3}}{2},\frac{M_{2}-\sqrt{3} M_{3}}{2},M_{1})}
  \MOOJointRow{\{C_{2\perp}\Theta\mathbin{\Vert} \sigma_{d3}\}}{(\frac{n_{x}-\sqrt{3} n_{y}}{2},\frac{-\sqrt{3} n_{x}-n_{y}}{2},n_{z})}{-A}{B}{(\frac{-\sqrt{3} P_{2}+P_{3}}{2},\frac{-P_{2}-\sqrt{3} P_{3}}{2},P_{1})}{(\frac{-\sqrt{3} M_{2}+M_{3}}{2},\frac{-M_{2}-\sqrt{3} M_{3}}{2},M_{1})}
  \MOOJointRow{\{C_{2\perp}\Theta\mathbin{\Vert} \sigma_{x}\}}{(-n_{x},n_{y},n_{z})}{-A}{B}{(-P_{3},P_{2},P_{1})}{(-M_{3},M_{2},M_{1})}
  \MOOJointRow{\{C_{2\perp}\Theta\mathbin{\Vert} \sigma_{d2}\}}{(\frac{n_{x}+\sqrt{3} n_{y}}{2},\frac{\sqrt{3} n_{x}-n_{y}}{2},n_{z})}{-A}{B}{(\frac{\sqrt{3} P_{2}+P_{3}}{2},\frac{-P_{2}+\sqrt{3} P_{3}}{2},P_{1})}{(\frac{\sqrt{3} M_{2}+M_{3}}{2},\frac{-M_{2}+\sqrt{3} M_{3}}{2},M_{1})}
}
\MOOJointEndTable

\MOOJointTable{Wyckoff MOOs and tensorial forms for \mbox{\texttt{189.1.2.1.L}}, \mbox{\texttt{190.1.2.1.L}}}{tab:magnetic-orientation-146,tab:moo-responses-146}
\MOOJointClass{2}{a}{\(G_{a}=\bigl\{\)\(\{E\mathbin{\Vert} E\}\),\allowbreak{} \(\{E\mathbin{\Vert} C_{3}^{+}\}\),\allowbreak{} \(\{E\mathbin{\Vert} C_{3}^{-}\}\),\allowbreak{} \(\{E\mathbin{\Vert} \sigma_{z}\}\),\allowbreak{} \(\{E\mathbin{\Vert} S_{3}^{+}\}\),\allowbreak{} \(\{E\mathbin{\Vert} S_{3}^{-}\}\),\allowbreak{} \(\{C_{2\perp}\mathbin{\Vert} C_{23}^{''}\}\),\allowbreak{} \(\{C_{2\perp}\mathbin{\Vert} C_{2y}\}\),\allowbreak{} \(\{C_{2\perp}\mathbin{\Vert} C_{22}^{''}\}\),\allowbreak{} \(\{C_{2\perp}\mathbin{\Vert} \sigma_{d3}\}\),\allowbreak{} \(\{C_{2\perp}\mathbin{\Vert} \sigma_{x}\}\),\allowbreak{} \(\{C_{2\perp}\mathbin{\Vert} \sigma_{d2}\}\)\(\bigr\}\)}{
  \MOOJointRow{\{E\mathbin{\Vert} E\}}{(0,0,1)}{0}{0}{(0,0,0)}{(0,0,0)}
  \MOOJointRow{\{\Theta\mathbin{\Vert} C_{23}^{''}\}}{(0,0,-1)}{0}{0}{(0,0,0)}{(0,0,0)}
}
\MOOJointClass{6}{b}{\(G_{b}=\bigl\{\)\(\{E\mathbin{\Vert} E\}\),\allowbreak{} \(\{\Theta\mathbin{\Vert} C_{23}^{''}\}\),\allowbreak{} \(\{C_{2\perp}\Theta\mathbin{\Vert} \sigma_{z}\}\),\allowbreak{} \(\{C_{2\perp}\mathbin{\Vert} \sigma_{d3}\}\)\(\bigr\}\)}{
  \MOOJointRow{\{E\mathbin{\Vert} E\}}{(\sqrt{3},-1,0)}{0}{0}{(-\sqrt{3} P_{1},P_{1},0)}{(\frac{M_{1}}{\sqrt{3}},M_{1},0)}
  \MOOJointRow{\{E\mathbin{\Vert} C_{3}^{+}\}}{(0,2,0)}{0}{0}{(0,-2 P_{1},0)}{(\frac{-2 M_{1}}{\sqrt{3}},0,0)}
  \MOOJointRow{\{E\mathbin{\Vert} C_{3}^{-}\}}{(-\sqrt{3},-1,0)}{0}{0}{(\sqrt{3} P_{1},P_{1},0)}{(\frac{M_{1}}{\sqrt{3}},-M_{1},0)}
  \MOOJointRow{\{E\mathbin{\Vert} \sigma_{z}\}}{(-\sqrt{3},1,0)}{0}{0}{(-\sqrt{3} P_{1},P_{1},0)}{(-\frac{M_{1}}{\sqrt{3}},-M_{1},0)}
  \MOOJointRow{\{E\mathbin{\Vert} S_{3}^{+}\}}{(0,-2,0)}{0}{0}{(0,-2 P_{1},0)}{(\frac{2 M_{1}}{\sqrt{3}},0,0)}
  \MOOJointRow{\{E\mathbin{\Vert} S_{3}^{-}\}}{(\sqrt{3},1,0)}{0}{0}{(\sqrt{3} P_{1},P_{1},0)}{(-\frac{M_{1}}{\sqrt{3}},M_{1},0)}
}
\MOOJointClass{6}{c}{\(G_{c}=\bigl\{\)\(\{E\mathbin{\Vert} E\}\),\allowbreak{} \(\{\Theta\mathbin{\Vert} \sigma_{d3}\}\),\allowbreak{} \(\{C_{2\perp}\Theta\mathbin{\Vert} \sigma_{z}\}\),\allowbreak{} \(\{C_{2\perp}\mathbin{\Vert} C_{23}^{''}\}\)\(\bigr\}\)}{
  \MOOJointRow{\{E\mathbin{\Vert} E\}}{(1,\sqrt{3},0)}{0}{B}{(-\sqrt{3} P_{1},P_{1},0)}{(-\sqrt{3} M_{1},M_{1},0)}
  \MOOJointRow{\{E\mathbin{\Vert} C_{3}^{+}\}}{(-2,0,0)}{0}{B}{(0,-2 P_{1},0)}{(0,-2 M_{1},0)}
  \MOOJointRow{\{E\mathbin{\Vert} C_{3}^{-}\}}{(1,-\sqrt{3},0)}{0}{B}{(\sqrt{3} P_{1},P_{1},0)}{(\sqrt{3} M_{1},M_{1},0)}
  \MOOJointRow{\{E\mathbin{\Vert} \sigma_{z}\}}{(-1,-\sqrt{3},0)}{0}{-B}{(-\sqrt{3} P_{1},P_{1},0)}{(\sqrt{3} M_{1},-M_{1},0)}
  \MOOJointRow{\{E\mathbin{\Vert} S_{3}^{+}\}}{(2,0,0)}{0}{-B}{(0,-2 P_{1},0)}{(0,2 M_{1},0)}
  \MOOJointRow{\{E\mathbin{\Vert} S_{3}^{-}\}}{(-1,\sqrt{3},0)}{0}{-B}{(\sqrt{3} P_{1},P_{1},0)}{(-\sqrt{3} M_{1},-M_{1},0)}
}
\MOOJointClass{12}{d}{\(G_{d}=\bigl\{\)\(\{E\mathbin{\Vert} E\}\),\allowbreak{} \(\{C_{2\perp}\mathbin{\Vert} C_{23}^{''}\}\)\(\bigr\}\)}{
  \MOOJointRow{\{E\mathbin{\Vert} E\}}{(n_{x},\sqrt{3} n_{x},n_{z})}{A}{B}{(-\sqrt{3} P_{1},P_{1},0)}{(-\sqrt{3} M_{1},M_{1},0)}
  \MOOJointRow{\{E\mathbin{\Vert} C_{3}^{+}\}}{(-2 n_{x},0,n_{z})}{A}{B}{(0,-2 P_{1},0)}{(0,-2 M_{1},0)}
  \MOOJointRow{\{E\mathbin{\Vert} C_{3}^{-}\}}{(n_{x},-\sqrt{3} n_{x},n_{z})}{A}{B}{(\sqrt{3} P_{1},P_{1},0)}{(\sqrt{3} M_{1},M_{1},0)}
  \MOOJointRow{\{E\mathbin{\Vert} \sigma_{z}\}}{(-n_{x},-\sqrt{3} n_{x},n_{z})}{-A}{-B}{(-\sqrt{3} P_{1},P_{1},0)}{(\sqrt{3} M_{1},-M_{1},0)}
  \MOOJointRow{\{E\mathbin{\Vert} S_{3}^{+}\}}{(2 n_{x},0,n_{z})}{-A}{-B}{(0,-2 P_{1},0)}{(0,2 M_{1},0)}
  \MOOJointRow{\{E\mathbin{\Vert} S_{3}^{-}\}}{(-n_{x},\sqrt{3} n_{x},n_{z})}{-A}{-B}{(\sqrt{3} P_{1},P_{1},0)}{(-\sqrt{3} M_{1},-M_{1},0)}
  \MOOJointRow{\{\Theta\mathbin{\Vert} C_{23}^{''}\}}{(-n_{x},-\sqrt{3} n_{x},-n_{z})}{A}{-B}{(-\sqrt{3} P_{1},P_{1},0)}{(\sqrt{3} M_{1},-M_{1},0)}
  \MOOJointRow{\{\Theta\mathbin{\Vert} C_{2y}\}}{(-n_{x},\sqrt{3} n_{x},-n_{z})}{A}{-B}{(\sqrt{3} P_{1},P_{1},0)}{(-\sqrt{3} M_{1},-M_{1},0)}
  \MOOJointRow{\{\Theta\mathbin{\Vert} C_{22}^{''}\}}{(2 n_{x},0,-n_{z})}{A}{-B}{(0,-2 P_{1},0)}{(0,2 M_{1},0)}
  \MOOJointRow{\{\Theta\mathbin{\Vert} \sigma_{d3}\}}{(n_{x},\sqrt{3} n_{x},-n_{z})}{-A}{B}{(-\sqrt{3} P_{1},P_{1},0)}{(-\sqrt{3} M_{1},M_{1},0)}
  \MOOJointRow{\{\Theta\mathbin{\Vert} \sigma_{x}\}}{(n_{x},-\sqrt{3} n_{x},-n_{z})}{-A}{B}{(\sqrt{3} P_{1},P_{1},0)}{(\sqrt{3} M_{1},M_{1},0)}
  \MOOJointRow{\{\Theta\mathbin{\Vert} \sigma_{d2}\}}{(-2 n_{x},0,-n_{z})}{-A}{B}{(0,-2 P_{1},0)}{(0,-2 M_{1},0)}
}
\MOOJointClass{12}{e}{\(G_{e}=\bigl\{\)\(\{E\mathbin{\Vert} E\}\),\allowbreak{} \(\{C_{2\perp}\Theta\mathbin{\Vert} \sigma_{z}\}\)\(\bigr\}\)}{
  \MOOJointRow{\{E\mathbin{\Vert} E\}}{(n_{x},n_{y},0)}{0}{B}{(P_{2},P_{1},0)}{(M_{2},M_{1},0)}
  \MOOJointRow{\{E\mathbin{\Vert} C_{3}^{+}\}}{(\frac{-n_{x}-\sqrt{3} n_{y}}{2},\frac{\sqrt{3} n_{x}-n_{y}}{2},0)}{0}{B}{(\frac{-\sqrt{3} P_{1}-P_{2}}{2},\frac{-P_{1}+\sqrt{3} P_{2}}{2},0)}{(\frac{-\sqrt{3} M_{1}-M_{2}}{2},\frac{-M_{1}+\sqrt{3} M_{2}}{2},0)}
  \MOOJointRow{\{E\mathbin{\Vert} C_{3}^{-}\}}{(\frac{-n_{x}+\sqrt{3} n_{y}}{2},\frac{-\sqrt{3} n_{x}-n_{y}}{2},0)}{0}{B}{(\frac{\sqrt{3} P_{1}-P_{2}}{2},\frac{-P_{1}-\sqrt{3} P_{2}}{2},0)}{(\frac{\sqrt{3} M_{1}-M_{2}}{2},\frac{-M_{1}-\sqrt{3} M_{2}}{2},0)}
  \MOOJointRow{\{E\mathbin{\Vert} \sigma_{z}\}}{(-n_{x},-n_{y},0)}{0}{-B}{(P_{2},P_{1},0)}{(-M_{2},-M_{1},0)}
  \MOOJointRow{\{E\mathbin{\Vert} S_{3}^{+}\}}{(\frac{n_{x}+\sqrt{3} n_{y}}{2},\frac{-\sqrt{3} n_{x}+n_{y}}{2},0)}{0}{-B}{(\frac{-\sqrt{3} P_{1}-P_{2}}{2},\frac{-P_{1}+\sqrt{3} P_{2}}{2},0)}{(\frac{\sqrt{3} M_{1}+M_{2}}{2},\frac{M_{1}-\sqrt{3} M_{2}}{2},0)}
  \MOOJointRow{\{E\mathbin{\Vert} S_{3}^{-}\}}{(\frac{n_{x}-\sqrt{3} n_{y}}{2},\frac{\sqrt{3} n_{x}+n_{y}}{2},0)}{0}{-B}{(\frac{\sqrt{3} P_{1}-P_{2}}{2},\frac{-P_{1}-\sqrt{3} P_{2}}{2},0)}{(\frac{-\sqrt{3} M_{1}+M_{2}}{2},\frac{M_{1}+\sqrt{3} M_{2}}{2},0)}
  \MOOJointRow{\{\Theta\mathbin{\Vert} C_{23}^{''}\}}{(\frac{n_{x}-\sqrt{3} n_{y}}{2},\frac{-\sqrt{3} n_{x}-n_{y}}{2},0)}{0}{-B}{(\frac{-\sqrt{3} P_{1}+P_{2}}{2},\frac{-P_{1}-\sqrt{3} P_{2}}{2},0)}{(\frac{\sqrt{3} M_{1}-M_{2}}{2},\frac{M_{1}+\sqrt{3} M_{2}}{2},0)}
  \MOOJointRow{\{\Theta\mathbin{\Vert} C_{2y}\}}{(-n_{x},n_{y},0)}{0}{-B}{(-P_{2},P_{1},0)}{(M_{2},-M_{1},0)}
  \MOOJointRow{\{\Theta\mathbin{\Vert} C_{22}^{''}\}}{(\frac{n_{x}+\sqrt{3} n_{y}}{2},\frac{\sqrt{3} n_{x}-n_{y}}{2},0)}{0}{-B}{(\frac{\sqrt{3} P_{1}+P_{2}}{2},\frac{-P_{1}+\sqrt{3} P_{2}}{2},0)}{(\frac{-\sqrt{3} M_{1}-M_{2}}{2},\frac{M_{1}-\sqrt{3} M_{2}}{2},0)}
  \MOOJointRow{\{\Theta\mathbin{\Vert} \sigma_{d3}\}}{(\frac{-n_{x}+\sqrt{3} n_{y}}{2},\frac{\sqrt{3} n_{x}+n_{y}}{2},0)}{0}{B}{(\frac{-\sqrt{3} P_{1}+P_{2}}{2},\frac{-P_{1}-\sqrt{3} P_{2}}{2},0)}{(\frac{-\sqrt{3} M_{1}+M_{2}}{2},\frac{-M_{1}-\sqrt{3} M_{2}}{2},0)}
  \MOOJointRow{\{\Theta\mathbin{\Vert} \sigma_{x}\}}{(n_{x},-n_{y},0)}{0}{B}{(-P_{2},P_{1},0)}{(-M_{2},M_{1},0)}
  \MOOJointRow{\{\Theta\mathbin{\Vert} \sigma_{d2}\}}{(\frac{-n_{x}-\sqrt{3} n_{y}}{2},\frac{-\sqrt{3} n_{x}+n_{y}}{2},0)}{0}{B}{(\frac{\sqrt{3} P_{1}+P_{2}}{2},\frac{-P_{1}+\sqrt{3} P_{2}}{2},0)}{(\frac{\sqrt{3} M_{1}+M_{2}}{2},\frac{-M_{1}+\sqrt{3} M_{2}}{2},0)}
}
\MOOJointClass{12}{f}{\(G_{f}=\bigl\{\)\(\{E\mathbin{\Vert} E\}\),\allowbreak{} \(\{C_{2\perp}\mathbin{\Vert} \sigma_{d3}\}\)\(\bigr\}\)}{
  \MOOJointRow{\{E\mathbin{\Vert} E\}}{(\sqrt{3} n_{x},-n_{x},n_{z})}{0}{0}{(-\sqrt{3} P_{2},P_{2},P_{1})}{(\frac{M_{1}}{\sqrt{3}},M_{1},0)}
  \MOOJointRow{\{E\mathbin{\Vert} C_{3}^{+}\}}{(0,2 n_{x},n_{z})}{0}{0}{(0,-2 P_{2},P_{1})}{(\frac{-2 M_{1}}{\sqrt{3}},0,0)}
  \MOOJointRow{\{E\mathbin{\Vert} C_{3}^{-}\}}{(-\sqrt{3} n_{x},-n_{x},n_{z})}{0}{0}{(\sqrt{3} P_{2},P_{2},P_{1})}{(\frac{M_{1}}{\sqrt{3}},-M_{1},0)}
  \MOOJointRow{\{E\mathbin{\Vert} \sigma_{z}\}}{(-\sqrt{3} n_{x},n_{x},n_{z})}{0}{0}{(-\sqrt{3} P_{2},P_{2},-P_{1})}{(-\frac{M_{1}}{\sqrt{3}},-M_{1},0)}
  \MOOJointRow{\{E\mathbin{\Vert} S_{3}^{+}\}}{(0,-2 n_{x},n_{z})}{0}{0}{(0,-2 P_{2},-P_{1})}{(\frac{2 M_{1}}{\sqrt{3}},0,0)}
  \MOOJointRow{\{E\mathbin{\Vert} S_{3}^{-}\}}{(\sqrt{3} n_{x},n_{x},n_{z})}{0}{0}{(\sqrt{3} P_{2},P_{2},-P_{1})}{(-\frac{M_{1}}{\sqrt{3}},M_{1},0)}
  \MOOJointRow{\{\Theta\mathbin{\Vert} C_{23}^{''}\}}{(\sqrt{3} n_{x},-n_{x},-n_{z})}{0}{0}{(-\sqrt{3} P_{2},P_{2},-P_{1})}{(\frac{M_{1}}{\sqrt{3}},M_{1},0)}
  \MOOJointRow{\{\Theta\mathbin{\Vert} C_{2y}\}}{(-\sqrt{3} n_{x},-n_{x},-n_{z})}{0}{0}{(\sqrt{3} P_{2},P_{2},-P_{1})}{(\frac{M_{1}}{\sqrt{3}},-M_{1},0)}
  \MOOJointRow{\{\Theta\mathbin{\Vert} C_{22}^{''}\}}{(0,2 n_{x},-n_{z})}{0}{0}{(0,-2 P_{2},-P_{1})}{(\frac{-2 M_{1}}{\sqrt{3}},0,0)}
  \MOOJointRow{\{\Theta\mathbin{\Vert} \sigma_{d3}\}}{(-\sqrt{3} n_{x},n_{x},-n_{z})}{0}{0}{(-\sqrt{3} P_{2},P_{2},P_{1})}{(-\frac{M_{1}}{\sqrt{3}},-M_{1},0)}
  \MOOJointRow{\{\Theta\mathbin{\Vert} \sigma_{x}\}}{(\sqrt{3} n_{x},n_{x},-n_{z})}{0}{0}{(\sqrt{3} P_{2},P_{2},P_{1})}{(-\frac{M_{1}}{\sqrt{3}},M_{1},0)}
  \MOOJointRow{\{\Theta\mathbin{\Vert} \sigma_{d2}\}}{(0,-2 n_{x},-n_{z})}{0}{0}{(0,-2 P_{2},P_{1})}{(\frac{2 M_{1}}{\sqrt{3}},0,0)}
}
\MOOJointClass{24}{g}{\(G_{g}=\bigl\{\)\(\{E\mathbin{\Vert} E\}\)\(\bigr\}\)}{
  \MOOJointRow{\{E\mathbin{\Vert} E\}}{(n_{x},n_{y},n_{z})}{A}{B}{(P_{3},P_{2},P_{1})}{(M_{3},M_{2},M_{1})}
  \MOOJointRow{\{E\mathbin{\Vert} C_{3}^{+}\}}{(\frac{-n_{x}-\sqrt{3} n_{y}}{2},\frac{\sqrt{3} n_{x}-n_{y}}{2},n_{z})}{A}{B}{(\frac{-\sqrt{3} P_{2}-P_{3}}{2},\frac{-P_{2}+\sqrt{3} P_{3}}{2},P_{1})}{(\frac{-\sqrt{3} M_{2}-M_{3}}{2},\frac{-M_{2}+\sqrt{3} M_{3}}{2},M_{1})}
  \MOOJointRow{\{E\mathbin{\Vert} C_{3}^{-}\}}{(\frac{-n_{x}+\sqrt{3} n_{y}}{2},\frac{-\sqrt{3} n_{x}-n_{y}}{2},n_{z})}{A}{B}{(\frac{\sqrt{3} P_{2}-P_{3}}{2},\frac{-P_{2}-\sqrt{3} P_{3}}{2},P_{1})}{(\frac{\sqrt{3} M_{2}-M_{3}}{2},\frac{-M_{2}-\sqrt{3} M_{3}}{2},M_{1})}
  \MOOJointRow{\{E\mathbin{\Vert} \sigma_{z}\}}{(-n_{x},-n_{y},n_{z})}{-A}{-B}{(P_{3},P_{2},-P_{1})}{(-M_{3},-M_{2},M_{1})}
  \MOOJointRow{\{E\mathbin{\Vert} S_{3}^{+}\}}{(\frac{n_{x}+\sqrt{3} n_{y}}{2},\frac{-\sqrt{3} n_{x}+n_{y}}{2},n_{z})}{-A}{-B}{(\frac{-\sqrt{3} P_{2}-P_{3}}{2},\frac{-P_{2}+\sqrt{3} P_{3}}{2},-P_{1})}{(\frac{\sqrt{3} M_{2}+M_{3}}{2},\frac{M_{2}-\sqrt{3} M_{3}}{2},M_{1})}
  \MOOJointRow{\{E\mathbin{\Vert} S_{3}^{-}\}}{(\frac{n_{x}-\sqrt{3} n_{y}}{2},\frac{\sqrt{3} n_{x}+n_{y}}{2},n_{z})}{-A}{-B}{(\frac{\sqrt{3} P_{2}-P_{3}}{2},\frac{-P_{2}-\sqrt{3} P_{3}}{2},-P_{1})}{(\frac{-\sqrt{3} M_{2}+M_{3}}{2},\frac{M_{2}+\sqrt{3} M_{3}}{2},M_{1})}
  \MOOJointRow{\{\Theta\mathbin{\Vert} C_{23}^{''}\}}{(\frac{n_{x}-\sqrt{3} n_{y}}{2},\frac{-\sqrt{3} n_{x}-n_{y}}{2},-n_{z})}{A}{-B}{(\frac{-\sqrt{3} P_{2}+P_{3}}{2},\frac{-P_{2}-\sqrt{3} P_{3}}{2},-P_{1})}{(\frac{\sqrt{3} M_{2}-M_{3}}{2},\frac{M_{2}+\sqrt{3} M_{3}}{2},M_{1})}
  \MOOJointRow{\{\Theta\mathbin{\Vert} C_{2y}\}}{(-n_{x},n_{y},-n_{z})}{A}{-B}{(-P_{3},P_{2},-P_{1})}{(M_{3},-M_{2},M_{1})}
  \MOOJointRow{\{\Theta\mathbin{\Vert} C_{22}^{''}\}}{(\frac{n_{x}+\sqrt{3} n_{y}}{2},\frac{\sqrt{3} n_{x}-n_{y}}{2},-n_{z})}{A}{-B}{(\frac{\sqrt{3} P_{2}+P_{3}}{2},\frac{-P_{2}+\sqrt{3} P_{3}}{2},-P_{1})}{(\frac{-\sqrt{3} M_{2}-M_{3}}{2},\frac{M_{2}-\sqrt{3} M_{3}}{2},M_{1})}
  \MOOJointRow{\{\Theta\mathbin{\Vert} \sigma_{d3}\}}{(\frac{-n_{x}+\sqrt{3} n_{y}}{2},\frac{\sqrt{3} n_{x}+n_{y}}{2},-n_{z})}{-A}{B}{(\frac{-\sqrt{3} P_{2}+P_{3}}{2},\frac{-P_{2}-\sqrt{3} P_{3}}{2},P_{1})}{(\frac{-\sqrt{3} M_{2}+M_{3}}{2},\frac{-M_{2}-\sqrt{3} M_{3}}{2},M_{1})}
  \MOOJointRow{\{\Theta\mathbin{\Vert} \sigma_{x}\}}{(n_{x},-n_{y},-n_{z})}{-A}{B}{(-P_{3},P_{2},P_{1})}{(-M_{3},M_{2},M_{1})}
  \MOOJointRow{\{\Theta\mathbin{\Vert} \sigma_{d2}\}}{(\frac{-n_{x}-\sqrt{3} n_{y}}{2},\frac{-\sqrt{3} n_{x}+n_{y}}{2},-n_{z})}{-A}{B}{(\frac{\sqrt{3} P_{2}+P_{3}}{2},\frac{-P_{2}+\sqrt{3} P_{3}}{2},P_{1})}{(\frac{\sqrt{3} M_{2}+M_{3}}{2},\frac{-M_{2}+\sqrt{3} M_{3}}{2},M_{1})}
  \MOOJointRow{\{C_{2\perp}\Theta\mathbin{\Vert} E\}}{(-n_{x},-n_{y},-n_{z})}{A}{-B}{(P_{3},P_{2},P_{1})}{(-M_{3},-M_{2},-M_{1})}
  \MOOJointRow{\{C_{2\perp}\Theta\mathbin{\Vert} C_{3}^{+}\}}{(\frac{n_{x}+\sqrt{3} n_{y}}{2},\frac{-\sqrt{3} n_{x}+n_{y}}{2},-n_{z})}{A}{-B}{(\frac{-\sqrt{3} P_{2}-P_{3}}{2},\frac{-P_{2}+\sqrt{3} P_{3}}{2},P_{1})}{(\frac{\sqrt{3} M_{2}+M_{3}}{2},\frac{M_{2}-\sqrt{3} M_{3}}{2},-M_{1})}
  \MOOJointRow{\{C_{2\perp}\Theta\mathbin{\Vert} C_{3}^{-}\}}{(\frac{n_{x}-\sqrt{3} n_{y}}{2},\frac{\sqrt{3} n_{x}+n_{y}}{2},-n_{z})}{A}{-B}{(\frac{\sqrt{3} P_{2}-P_{3}}{2},\frac{-P_{2}-\sqrt{3} P_{3}}{2},P_{1})}{(\frac{-\sqrt{3} M_{2}+M_{3}}{2},\frac{M_{2}+\sqrt{3} M_{3}}{2},-M_{1})}
  \MOOJointRow{\{C_{2\perp}\Theta\mathbin{\Vert} \sigma_{z}\}}{(n_{x},n_{y},-n_{z})}{-A}{B}{(P_{3},P_{2},-P_{1})}{(M_{3},M_{2},-M_{1})}
  \MOOJointRow{\{C_{2\perp}\Theta\mathbin{\Vert} S_{3}^{+}\}}{(\frac{-n_{x}-\sqrt{3} n_{y}}{2},\frac{\sqrt{3} n_{x}-n_{y}}{2},-n_{z})}{-A}{B}{(\frac{-\sqrt{3} P_{2}-P_{3}}{2},\frac{-P_{2}+\sqrt{3} P_{3}}{2},-P_{1})}{(\frac{-\sqrt{3} M_{2}-M_{3}}{2},\frac{-M_{2}+\sqrt{3} M_{3}}{2},-M_{1})}
  \MOOJointRow{\{C_{2\perp}\Theta\mathbin{\Vert} S_{3}^{-}\}}{(\frac{-n_{x}+\sqrt{3} n_{y}}{2},\frac{-\sqrt{3} n_{x}-n_{y}}{2},-n_{z})}{-A}{B}{(\frac{\sqrt{3} P_{2}-P_{3}}{2},\frac{-P_{2}-\sqrt{3} P_{3}}{2},-P_{1})}{(\frac{\sqrt{3} M_{2}-M_{3}}{2},\frac{-M_{2}-\sqrt{3} M_{3}}{2},-M_{1})}
  \MOOJointRow{\{C_{2\perp}\mathbin{\Vert} C_{23}^{''}\}}{(\frac{-n_{x}+\sqrt{3} n_{y}}{2},\frac{\sqrt{3} n_{x}+n_{y}}{2},n_{z})}{A}{B}{(\frac{-\sqrt{3} P_{2}+P_{3}}{2},\frac{-P_{2}-\sqrt{3} P_{3}}{2},-P_{1})}{(\frac{-\sqrt{3} M_{2}+M_{3}}{2},\frac{-M_{2}-\sqrt{3} M_{3}}{2},-M_{1})}
  \MOOJointRow{\{C_{2\perp}\mathbin{\Vert} C_{2y}\}}{(n_{x},-n_{y},n_{z})}{A}{B}{(-P_{3},P_{2},-P_{1})}{(-M_{3},M_{2},-M_{1})}
  \MOOJointRow{\{C_{2\perp}\mathbin{\Vert} C_{22}^{''}\}}{(\frac{-n_{x}-\sqrt{3} n_{y}}{2},\frac{-\sqrt{3} n_{x}+n_{y}}{2},n_{z})}{A}{B}{(\frac{\sqrt{3} P_{2}+P_{3}}{2},\frac{-P_{2}+\sqrt{3} P_{3}}{2},-P_{1})}{(\frac{\sqrt{3} M_{2}+M_{3}}{2},\frac{-M_{2}+\sqrt{3} M_{3}}{2},-M_{1})}
  \MOOJointRow{\{C_{2\perp}\mathbin{\Vert} \sigma_{d3}\}}{(\frac{n_{x}-\sqrt{3} n_{y}}{2},\frac{-\sqrt{3} n_{x}-n_{y}}{2},n_{z})}{-A}{-B}{(\frac{-\sqrt{3} P_{2}+P_{3}}{2},\frac{-P_{2}-\sqrt{3} P_{3}}{2},P_{1})}{(\frac{\sqrt{3} M_{2}-M_{3}}{2},\frac{M_{2}+\sqrt{3} M_{3}}{2},-M_{1})}
  \MOOJointRow{\{C_{2\perp}\mathbin{\Vert} \sigma_{x}\}}{(-n_{x},n_{y},n_{z})}{-A}{-B}{(-P_{3},P_{2},P_{1})}{(M_{3},-M_{2},-M_{1})}
  \MOOJointRow{\{C_{2\perp}\mathbin{\Vert} \sigma_{d2}\}}{(\frac{n_{x}+\sqrt{3} n_{y}}{2},\frac{\sqrt{3} n_{x}-n_{y}}{2},n_{z})}{-A}{-B}{(\frac{\sqrt{3} P_{2}+P_{3}}{2},\frac{-P_{2}+\sqrt{3} P_{3}}{2},P_{1})}{(\frac{-\sqrt{3} M_{2}-M_{3}}{2},\frac{M_{2}-\sqrt{3} M_{3}}{2},-M_{1})}
}
\MOOJointEndTable

\MOOJointTable{Wyckoff MOOs and tensorial forms for \mbox{\texttt{189.1.2.2.L}}, \mbox{\texttt{190.1.2.2.L}}}{tab:magnetic-orientation-147,tab:moo-responses-147}
\MOOJointClass{2}{a}{\(G_{a}=\bigl\{\)\(\{E\mathbin{\Vert} E\}\),\allowbreak{} \(\{E\mathbin{\Vert} C_{3}^{+}\}\),\allowbreak{} \(\{E\mathbin{\Vert} C_{3}^{-}\}\),\allowbreak{} \(\{\Theta\mathbin{\Vert} \sigma_{z}\}\),\allowbreak{} \(\{\Theta\mathbin{\Vert} S_{3}^{+}\}\),\allowbreak{} \(\{\Theta\mathbin{\Vert} S_{3}^{-}\}\),\allowbreak{} \(\{C_{2\perp}\Theta\mathbin{\Vert} \sigma_{d3}\}\),\allowbreak{} \(\{C_{2\perp}\Theta\mathbin{\Vert} \sigma_{x}\}\),\allowbreak{} \(\{C_{2\perp}\Theta\mathbin{\Vert} \sigma_{d2}\}\),\allowbreak{} \(\{C_{2\perp}\mathbin{\Vert} C_{23}^{''}\}\),\allowbreak{} \(\{C_{2\perp}\mathbin{\Vert} C_{2y}\}\),\allowbreak{} \(\{C_{2\perp}\mathbin{\Vert} C_{22}^{''}\}\)\(\bigr\}\)}{
  \MOOJointRow{\{E\mathbin{\Vert} E\}}{(0,0,1)}{0}{B}{(0,0,0)}{(0,0,0)}
  \MOOJointRow{\{E\mathbin{\Vert} \sigma_{d3}\}}{(0,0,-1)}{0}{-B}{(0,0,0)}{(0,0,0)}
}
\MOOJointClass{6}{b}{\(G_{b}=\bigl\{\)\(\{E\mathbin{\Vert} E\}\),\allowbreak{} \(\{\Theta\mathbin{\Vert} C_{23}^{''}\}\),\allowbreak{} \(\{C_{2\perp}\Theta\mathbin{\Vert} \sigma_{d3}\}\),\allowbreak{} \(\{C_{2\perp}\mathbin{\Vert} \sigma_{z}\}\)\(\bigr\}\)}{
  \MOOJointRow{\{E\mathbin{\Vert} E\}}{(\sqrt{3},-1,0)}{0}{0}{(-\sqrt{3} P_{1},P_{1},0)}{(0,0,M_{1})}
  \MOOJointRow{\{E\mathbin{\Vert} C_{3}^{+}\}}{(0,2,0)}{0}{0}{(0,-2 P_{1},0)}{(0,0,M_{1})}
  \MOOJointRow{\{E\mathbin{\Vert} C_{3}^{-}\}}{(-\sqrt{3},-1,0)}{0}{0}{(\sqrt{3} P_{1},P_{1},0)}{(0,0,M_{1})}
  \MOOJointRow{\{E\mathbin{\Vert} \sigma_{d3}\}}{(-\sqrt{3},1,0)}{0}{0}{(-\sqrt{3} P_{1},P_{1},0)}{(0,0,-M_{1})}
  \MOOJointRow{\{E\mathbin{\Vert} \sigma_{x}\}}{(\sqrt{3},1,0)}{0}{0}{(\sqrt{3} P_{1},P_{1},0)}{(0,0,-M_{1})}
  \MOOJointRow{\{E\mathbin{\Vert} \sigma_{d2}\}}{(0,-2,0)}{0}{0}{(0,-2 P_{1},0)}{(0,0,-M_{1})}
}
\MOOJointClass{6}{c}{\(G_{c}=\bigl\{\)\(\{E\mathbin{\Vert} E\}\),\allowbreak{} \(\{E\mathbin{\Vert} \sigma_{d3}\}\),\allowbreak{} \(\{C_{2\perp}\mathbin{\Vert} \sigma_{z}\}\),\allowbreak{} \(\{C_{2\perp}\mathbin{\Vert} C_{23}^{''}\}\)\(\bigr\}\)}{
  \MOOJointRow{\{E\mathbin{\Vert} E\}}{(1,\sqrt{3},0)}{0}{0}{(-\sqrt{3} P_{1},P_{1},0)}{(0,0,0)}
  \MOOJointRow{\{E\mathbin{\Vert} C_{3}^{+}\}}{(-2,0,0)}{0}{0}{(0,-2 P_{1},0)}{(0,0,0)}
  \MOOJointRow{\{E\mathbin{\Vert} C_{3}^{-}\}}{(1,-\sqrt{3},0)}{0}{0}{(\sqrt{3} P_{1},P_{1},0)}{(0,0,0)}
  \MOOJointRow{\{\Theta\mathbin{\Vert} \sigma_{z}\}}{(-1,-\sqrt{3},0)}{0}{0}{(-\sqrt{3} P_{1},P_{1},0)}{(0,0,0)}
  \MOOJointRow{\{\Theta\mathbin{\Vert} S_{3}^{+}\}}{(2,0,0)}{0}{0}{(0,-2 P_{1},0)}{(0,0,0)}
  \MOOJointRow{\{\Theta\mathbin{\Vert} S_{3}^{-}\}}{(-1,\sqrt{3},0)}{0}{0}{(\sqrt{3} P_{1},P_{1},0)}{(0,0,0)}
}
\MOOJointClass{12}{d}{\(G_{d}=\bigl\{\)\(\{E\mathbin{\Vert} E\}\),\allowbreak{} \(\{C_{2\perp}\mathbin{\Vert} C_{23}^{''}\}\)\(\bigr\}\)}{
  \MOOJointRow{\{E\mathbin{\Vert} E\}}{(n_{x},\sqrt{3} n_{x},n_{z})}{A}{B}{(-\sqrt{3} P_{1},P_{1},0)}{(-\sqrt{3} M_{1},M_{1},0)}
  \MOOJointRow{\{E\mathbin{\Vert} C_{3}^{+}\}}{(-2 n_{x},0,n_{z})}{A}{B}{(0,-2 P_{1},0)}{(0,-2 M_{1},0)}
  \MOOJointRow{\{E\mathbin{\Vert} C_{3}^{-}\}}{(n_{x},-\sqrt{3} n_{x},n_{z})}{A}{B}{(\sqrt{3} P_{1},P_{1},0)}{(\sqrt{3} M_{1},M_{1},0)}
  \MOOJointRow{\{E\mathbin{\Vert} \sigma_{d3}\}}{(n_{x},\sqrt{3} n_{x},-n_{z})}{-A}{-B}{(-\sqrt{3} P_{1},P_{1},0)}{(\sqrt{3} M_{1},-M_{1},0)}
  \MOOJointRow{\{E\mathbin{\Vert} \sigma_{x}\}}{(n_{x},-\sqrt{3} n_{x},-n_{z})}{-A}{-B}{(\sqrt{3} P_{1},P_{1},0)}{(-\sqrt{3} M_{1},-M_{1},0)}
  \MOOJointRow{\{E\mathbin{\Vert} \sigma_{d2}\}}{(-2 n_{x},0,-n_{z})}{-A}{-B}{(0,-2 P_{1},0)}{(0,2 M_{1},0)}
  \MOOJointRow{\{\Theta\mathbin{\Vert} \sigma_{z}\}}{(-n_{x},-\sqrt{3} n_{x},n_{z})}{-A}{B}{(-\sqrt{3} P_{1},P_{1},0)}{(-\sqrt{3} M_{1},M_{1},0)}
  \MOOJointRow{\{\Theta\mathbin{\Vert} S_{3}^{+}\}}{(2 n_{x},0,n_{z})}{-A}{B}{(0,-2 P_{1},0)}{(0,-2 M_{1},0)}
  \MOOJointRow{\{\Theta\mathbin{\Vert} S_{3}^{-}\}}{(-n_{x},\sqrt{3} n_{x},n_{z})}{-A}{B}{(\sqrt{3} P_{1},P_{1},0)}{(\sqrt{3} M_{1},M_{1},0)}
  \MOOJointRow{\{\Theta\mathbin{\Vert} C_{23}^{''}\}}{(-n_{x},-\sqrt{3} n_{x},-n_{z})}{A}{-B}{(-\sqrt{3} P_{1},P_{1},0)}{(\sqrt{3} M_{1},-M_{1},0)}
  \MOOJointRow{\{\Theta\mathbin{\Vert} C_{2y}\}}{(-n_{x},\sqrt{3} n_{x},-n_{z})}{A}{-B}{(\sqrt{3} P_{1},P_{1},0)}{(-\sqrt{3} M_{1},-M_{1},0)}
  \MOOJointRow{\{\Theta\mathbin{\Vert} C_{22}^{''}\}}{(2 n_{x},0,-n_{z})}{A}{-B}{(0,-2 P_{1},0)}{(0,2 M_{1},0)}
}
\MOOJointClass{12}{e}{\(G_{e}=\bigl\{\)\(\{E\mathbin{\Vert} E\}\),\allowbreak{} \(\{C_{2\perp}\mathbin{\Vert} \sigma_{z}\}\)\(\bigr\}\)}{
  \MOOJointRow{\{E\mathbin{\Vert} E\}}{(n_{x},n_{y},0)}{0}{0}{(P_{2},P_{1},0)}{(0,0,M_{1})}
  \MOOJointRow{\{E\mathbin{\Vert} C_{3}^{+}\}}{(\frac{-n_{x}-\sqrt{3} n_{y}}{2},\frac{\sqrt{3} n_{x}-n_{y}}{2},0)}{0}{0}{(\frac{-\sqrt{3} P_{1}-P_{2}}{2},\frac{-P_{1}+\sqrt{3} P_{2}}{2},0)}{(0,0,M_{1})}
  \MOOJointRow{\{E\mathbin{\Vert} C_{3}^{-}\}}{(\frac{-n_{x}+\sqrt{3} n_{y}}{2},\frac{-\sqrt{3} n_{x}-n_{y}}{2},0)}{0}{0}{(\frac{\sqrt{3} P_{1}-P_{2}}{2},\frac{-P_{1}-\sqrt{3} P_{2}}{2},0)}{(0,0,M_{1})}
  \MOOJointRow{\{E\mathbin{\Vert} \sigma_{d3}\}}{(\frac{-n_{x}+\sqrt{3} n_{y}}{2},\frac{\sqrt{3} n_{x}+n_{y}}{2},0)}{0}{0}{(\frac{-\sqrt{3} P_{1}+P_{2}}{2},\frac{-P_{1}-\sqrt{3} P_{2}}{2},0)}{(0,0,-M_{1})}
  \MOOJointRow{\{E\mathbin{\Vert} \sigma_{x}\}}{(n_{x},-n_{y},0)}{0}{0}{(-P_{2},P_{1},0)}{(0,0,-M_{1})}
  \MOOJointRow{\{E\mathbin{\Vert} \sigma_{d2}\}}{(\frac{-n_{x}-\sqrt{3} n_{y}}{2},\frac{-\sqrt{3} n_{x}+n_{y}}{2},0)}{0}{0}{(\frac{\sqrt{3} P_{1}+P_{2}}{2},\frac{-P_{1}+\sqrt{3} P_{2}}{2},0)}{(0,0,-M_{1})}
  \MOOJointRow{\{\Theta\mathbin{\Vert} \sigma_{z}\}}{(-n_{x},-n_{y},0)}{0}{0}{(P_{2},P_{1},0)}{(0,0,-M_{1})}
  \MOOJointRow{\{\Theta\mathbin{\Vert} S_{3}^{+}\}}{(\frac{n_{x}+\sqrt{3} n_{y}}{2},\frac{-\sqrt{3} n_{x}+n_{y}}{2},0)}{0}{0}{(\frac{-\sqrt{3} P_{1}-P_{2}}{2},\frac{-P_{1}+\sqrt{3} P_{2}}{2},0)}{(0,0,-M_{1})}
  \MOOJointRow{\{\Theta\mathbin{\Vert} S_{3}^{-}\}}{(\frac{n_{x}-\sqrt{3} n_{y}}{2},\frac{\sqrt{3} n_{x}+n_{y}}{2},0)}{0}{0}{(\frac{\sqrt{3} P_{1}-P_{2}}{2},\frac{-P_{1}-\sqrt{3} P_{2}}{2},0)}{(0,0,-M_{1})}
  \MOOJointRow{\{\Theta\mathbin{\Vert} C_{23}^{''}\}}{(\frac{n_{x}-\sqrt{3} n_{y}}{2},\frac{-\sqrt{3} n_{x}-n_{y}}{2},0)}{0}{0}{(\frac{-\sqrt{3} P_{1}+P_{2}}{2},\frac{-P_{1}-\sqrt{3} P_{2}}{2},0)}{(0,0,M_{1})}
  \MOOJointRow{\{\Theta\mathbin{\Vert} C_{2y}\}}{(-n_{x},n_{y},0)}{0}{0}{(-P_{2},P_{1},0)}{(0,0,M_{1})}
  \MOOJointRow{\{\Theta\mathbin{\Vert} C_{22}^{''}\}}{(\frac{n_{x}+\sqrt{3} n_{y}}{2},\frac{\sqrt{3} n_{x}-n_{y}}{2},0)}{0}{0}{(\frac{\sqrt{3} P_{1}+P_{2}}{2},\frac{-P_{1}+\sqrt{3} P_{2}}{2},0)}{(0,0,M_{1})}
}
\MOOJointClass{12}{f}{\(G_{f}=\bigl\{\)\(\{E\mathbin{\Vert} E\}\),\allowbreak{} \(\{C_{2\perp}\Theta\mathbin{\Vert} \sigma_{d3}\}\)\(\bigr\}\)}{
  \MOOJointRow{\{E\mathbin{\Vert} E\}}{(\sqrt{3} n_{x},-n_{x},n_{z})}{0}{B}{(-\sqrt{3} P_{2},P_{2},P_{1})}{(-\sqrt{3} M_{2},M_{2},M_{1})}
  \MOOJointRow{\{E\mathbin{\Vert} C_{3}^{+}\}}{(0,2 n_{x},n_{z})}{0}{B}{(0,-2 P_{2},P_{1})}{(0,-2 M_{2},M_{1})}
  \MOOJointRow{\{E\mathbin{\Vert} C_{3}^{-}\}}{(-\sqrt{3} n_{x},-n_{x},n_{z})}{0}{B}{(\sqrt{3} P_{2},P_{2},P_{1})}{(\sqrt{3} M_{2},M_{2},M_{1})}
  \MOOJointRow{\{E\mathbin{\Vert} \sigma_{d3}\}}{(-\sqrt{3} n_{x},n_{x},-n_{z})}{0}{-B}{(-\sqrt{3} P_{2},P_{2},P_{1})}{(\sqrt{3} M_{2},-M_{2},-M_{1})}
  \MOOJointRow{\{E\mathbin{\Vert} \sigma_{x}\}}{(\sqrt{3} n_{x},n_{x},-n_{z})}{0}{-B}{(\sqrt{3} P_{2},P_{2},P_{1})}{(-\sqrt{3} M_{2},-M_{2},-M_{1})}
  \MOOJointRow{\{E\mathbin{\Vert} \sigma_{d2}\}}{(0,-2 n_{x},-n_{z})}{0}{-B}{(0,-2 P_{2},P_{1})}{(0,2 M_{2},-M_{1})}
  \MOOJointRow{\{\Theta\mathbin{\Vert} \sigma_{z}\}}{(-\sqrt{3} n_{x},n_{x},n_{z})}{0}{B}{(-\sqrt{3} P_{2},P_{2},-P_{1})}{(-\sqrt{3} M_{2},M_{2},-M_{1})}
  \MOOJointRow{\{\Theta\mathbin{\Vert} S_{3}^{+}\}}{(0,-2 n_{x},n_{z})}{0}{B}{(0,-2 P_{2},-P_{1})}{(0,-2 M_{2},-M_{1})}
  \MOOJointRow{\{\Theta\mathbin{\Vert} S_{3}^{-}\}}{(\sqrt{3} n_{x},n_{x},n_{z})}{0}{B}{(\sqrt{3} P_{2},P_{2},-P_{1})}{(\sqrt{3} M_{2},M_{2},-M_{1})}
  \MOOJointRow{\{\Theta\mathbin{\Vert} C_{23}^{''}\}}{(\sqrt{3} n_{x},-n_{x},-n_{z})}{0}{-B}{(-\sqrt{3} P_{2},P_{2},-P_{1})}{(\sqrt{3} M_{2},-M_{2},M_{1})}
  \MOOJointRow{\{\Theta\mathbin{\Vert} C_{2y}\}}{(-\sqrt{3} n_{x},-n_{x},-n_{z})}{0}{-B}{(\sqrt{3} P_{2},P_{2},-P_{1})}{(-\sqrt{3} M_{2},-M_{2},M_{1})}
  \MOOJointRow{\{\Theta\mathbin{\Vert} C_{22}^{''}\}}{(0,2 n_{x},-n_{z})}{0}{-B}{(0,-2 P_{2},-P_{1})}{(0,2 M_{2},M_{1})}
}
\MOOJointClass{24}{g}{\(G_{g}=\bigl\{\)\(\{E\mathbin{\Vert} E\}\)\(\bigr\}\)}{
  \MOOJointRow{\{E\mathbin{\Vert} E\}}{(n_{x},n_{y},n_{z})}{A}{B}{(P_{3},P_{2},P_{1})}{(M_{3},M_{2},M_{1})}
  \MOOJointRow{\{E\mathbin{\Vert} C_{3}^{+}\}}{(\frac{-n_{x}-\sqrt{3} n_{y}}{2},\frac{\sqrt{3} n_{x}-n_{y}}{2},n_{z})}{A}{B}{(\frac{-\sqrt{3} P_{2}-P_{3}}{2},\frac{-P_{2}+\sqrt{3} P_{3}}{2},P_{1})}{(\frac{-\sqrt{3} M_{2}-M_{3}}{2},\frac{-M_{2}+\sqrt{3} M_{3}}{2},M_{1})}
  \MOOJointRow{\{E\mathbin{\Vert} C_{3}^{-}\}}{(\frac{-n_{x}+\sqrt{3} n_{y}}{2},\frac{-\sqrt{3} n_{x}-n_{y}}{2},n_{z})}{A}{B}{(\frac{\sqrt{3} P_{2}-P_{3}}{2},\frac{-P_{2}-\sqrt{3} P_{3}}{2},P_{1})}{(\frac{\sqrt{3} M_{2}-M_{3}}{2},\frac{-M_{2}-\sqrt{3} M_{3}}{2},M_{1})}
  \MOOJointRow{\{E\mathbin{\Vert} \sigma_{d3}\}}{(\frac{-n_{x}+\sqrt{3} n_{y}}{2},\frac{\sqrt{3} n_{x}+n_{y}}{2},-n_{z})}{-A}{-B}{(\frac{-\sqrt{3} P_{2}+P_{3}}{2},\frac{-P_{2}-\sqrt{3} P_{3}}{2},P_{1})}{(\frac{\sqrt{3} M_{2}-M_{3}}{2},\frac{M_{2}+\sqrt{3} M_{3}}{2},-M_{1})}
  \MOOJointRow{\{E\mathbin{\Vert} \sigma_{x}\}}{(n_{x},-n_{y},-n_{z})}{-A}{-B}{(-P_{3},P_{2},P_{1})}{(M_{3},-M_{2},-M_{1})}
  \MOOJointRow{\{E\mathbin{\Vert} \sigma_{d2}\}}{(\frac{-n_{x}-\sqrt{3} n_{y}}{2},\frac{-\sqrt{3} n_{x}+n_{y}}{2},-n_{z})}{-A}{-B}{(\frac{\sqrt{3} P_{2}+P_{3}}{2},\frac{-P_{2}+\sqrt{3} P_{3}}{2},P_{1})}{(\frac{-\sqrt{3} M_{2}-M_{3}}{2},\frac{M_{2}-\sqrt{3} M_{3}}{2},-M_{1})}
  \MOOJointRow{\{\Theta\mathbin{\Vert} \sigma_{z}\}}{(-n_{x},-n_{y},n_{z})}{-A}{B}{(P_{3},P_{2},-P_{1})}{(M_{3},M_{2},-M_{1})}
  \MOOJointRow{\{\Theta\mathbin{\Vert} S_{3}^{+}\}}{(\frac{n_{x}+\sqrt{3} n_{y}}{2},\frac{-\sqrt{3} n_{x}+n_{y}}{2},n_{z})}{-A}{B}{(\frac{-\sqrt{3} P_{2}-P_{3}}{2},\frac{-P_{2}+\sqrt{3} P_{3}}{2},-P_{1})}{(\frac{-\sqrt{3} M_{2}-M_{3}}{2},\frac{-M_{2}+\sqrt{3} M_{3}}{2},-M_{1})}
  \MOOJointRow{\{\Theta\mathbin{\Vert} S_{3}^{-}\}}{(\frac{n_{x}-\sqrt{3} n_{y}}{2},\frac{\sqrt{3} n_{x}+n_{y}}{2},n_{z})}{-A}{B}{(\frac{\sqrt{3} P_{2}-P_{3}}{2},\frac{-P_{2}-\sqrt{3} P_{3}}{2},-P_{1})}{(\frac{\sqrt{3} M_{2}-M_{3}}{2},\frac{-M_{2}-\sqrt{3} M_{3}}{2},-M_{1})}
  \MOOJointRow{\{\Theta\mathbin{\Vert} C_{23}^{''}\}}{(\frac{n_{x}-\sqrt{3} n_{y}}{2},\frac{-\sqrt{3} n_{x}-n_{y}}{2},-n_{z})}{A}{-B}{(\frac{-\sqrt{3} P_{2}+P_{3}}{2},\frac{-P_{2}-\sqrt{3} P_{3}}{2},-P_{1})}{(\frac{\sqrt{3} M_{2}-M_{3}}{2},\frac{M_{2}+\sqrt{3} M_{3}}{2},M_{1})}
  \MOOJointRow{\{\Theta\mathbin{\Vert} C_{2y}\}}{(-n_{x},n_{y},-n_{z})}{A}{-B}{(-P_{3},P_{2},-P_{1})}{(M_{3},-M_{2},M_{1})}
  \MOOJointRow{\{\Theta\mathbin{\Vert} C_{22}^{''}\}}{(\frac{n_{x}+\sqrt{3} n_{y}}{2},\frac{\sqrt{3} n_{x}-n_{y}}{2},-n_{z})}{A}{-B}{(\frac{\sqrt{3} P_{2}+P_{3}}{2},\frac{-P_{2}+\sqrt{3} P_{3}}{2},-P_{1})}{(\frac{-\sqrt{3} M_{2}-M_{3}}{2},\frac{M_{2}-\sqrt{3} M_{3}}{2},M_{1})}
  \MOOJointRow{\{C_{2\perp}\Theta\mathbin{\Vert} E\}}{(-n_{x},-n_{y},-n_{z})}{A}{-B}{(P_{3},P_{2},P_{1})}{(-M_{3},-M_{2},-M_{1})}
  \MOOJointRow{\{C_{2\perp}\Theta\mathbin{\Vert} C_{3}^{+}\}}{(\frac{n_{x}+\sqrt{3} n_{y}}{2},\frac{-\sqrt{3} n_{x}+n_{y}}{2},-n_{z})}{A}{-B}{(\frac{-\sqrt{3} P_{2}-P_{3}}{2},\frac{-P_{2}+\sqrt{3} P_{3}}{2},P_{1})}{(\frac{\sqrt{3} M_{2}+M_{3}}{2},\frac{M_{2}-\sqrt{3} M_{3}}{2},-M_{1})}
  \MOOJointRow{\{C_{2\perp}\Theta\mathbin{\Vert} C_{3}^{-}\}}{(\frac{n_{x}-\sqrt{3} n_{y}}{2},\frac{\sqrt{3} n_{x}+n_{y}}{2},-n_{z})}{A}{-B}{(\frac{\sqrt{3} P_{2}-P_{3}}{2},\frac{-P_{2}-\sqrt{3} P_{3}}{2},P_{1})}{(\frac{-\sqrt{3} M_{2}+M_{3}}{2},\frac{M_{2}+\sqrt{3} M_{3}}{2},-M_{1})}
  \MOOJointRow{\{C_{2\perp}\Theta\mathbin{\Vert} \sigma_{d3}\}}{(\frac{n_{x}-\sqrt{3} n_{y}}{2},\frac{-\sqrt{3} n_{x}-n_{y}}{2},n_{z})}{-A}{B}{(\frac{-\sqrt{3} P_{2}+P_{3}}{2},\frac{-P_{2}-\sqrt{3} P_{3}}{2},P_{1})}{(\frac{-\sqrt{3} M_{2}+M_{3}}{2},\frac{-M_{2}-\sqrt{3} M_{3}}{2},M_{1})}
  \MOOJointRow{\{C_{2\perp}\Theta\mathbin{\Vert} \sigma_{x}\}}{(-n_{x},n_{y},n_{z})}{-A}{B}{(-P_{3},P_{2},P_{1})}{(-M_{3},M_{2},M_{1})}
  \MOOJointRow{\{C_{2\perp}\Theta\mathbin{\Vert} \sigma_{d2}\}}{(\frac{n_{x}+\sqrt{3} n_{y}}{2},\frac{\sqrt{3} n_{x}-n_{y}}{2},n_{z})}{-A}{B}{(\frac{\sqrt{3} P_{2}+P_{3}}{2},\frac{-P_{2}+\sqrt{3} P_{3}}{2},P_{1})}{(\frac{\sqrt{3} M_{2}+M_{3}}{2},\frac{-M_{2}+\sqrt{3} M_{3}}{2},M_{1})}
  \MOOJointRow{\{C_{2\perp}\mathbin{\Vert} \sigma_{z}\}}{(n_{x},n_{y},-n_{z})}{-A}{-B}{(P_{3},P_{2},-P_{1})}{(-M_{3},-M_{2},M_{1})}
  \MOOJointRow{\{C_{2\perp}\mathbin{\Vert} S_{3}^{+}\}}{(\frac{-n_{x}-\sqrt{3} n_{y}}{2},\frac{\sqrt{3} n_{x}-n_{y}}{2},-n_{z})}{-A}{-B}{(\frac{-\sqrt{3} P_{2}-P_{3}}{2},\frac{-P_{2}+\sqrt{3} P_{3}}{2},-P_{1})}{(\frac{\sqrt{3} M_{2}+M_{3}}{2},\frac{M_{2}-\sqrt{3} M_{3}}{2},M_{1})}
  \MOOJointRow{\{C_{2\perp}\mathbin{\Vert} S_{3}^{-}\}}{(\frac{-n_{x}+\sqrt{3} n_{y}}{2},\frac{-\sqrt{3} n_{x}-n_{y}}{2},-n_{z})}{-A}{-B}{(\frac{\sqrt{3} P_{2}-P_{3}}{2},\frac{-P_{2}-\sqrt{3} P_{3}}{2},-P_{1})}{(\frac{-\sqrt{3} M_{2}+M_{3}}{2},\frac{M_{2}+\sqrt{3} M_{3}}{2},M_{1})}
  \MOOJointRow{\{C_{2\perp}\mathbin{\Vert} C_{23}^{''}\}}{(\frac{-n_{x}+\sqrt{3} n_{y}}{2},\frac{\sqrt{3} n_{x}+n_{y}}{2},n_{z})}{A}{B}{(\frac{-\sqrt{3} P_{2}+P_{3}}{2},\frac{-P_{2}-\sqrt{3} P_{3}}{2},-P_{1})}{(\frac{-\sqrt{3} M_{2}+M_{3}}{2},\frac{-M_{2}-\sqrt{3} M_{3}}{2},-M_{1})}
  \MOOJointRow{\{C_{2\perp}\mathbin{\Vert} C_{2y}\}}{(n_{x},-n_{y},n_{z})}{A}{B}{(-P_{3},P_{2},-P_{1})}{(-M_{3},M_{2},-M_{1})}
  \MOOJointRow{\{C_{2\perp}\mathbin{\Vert} C_{22}^{''}\}}{(\frac{-n_{x}-\sqrt{3} n_{y}}{2},\frac{-\sqrt{3} n_{x}+n_{y}}{2},n_{z})}{A}{B}{(\frac{\sqrt{3} P_{2}+P_{3}}{2},\frac{-P_{2}+\sqrt{3} P_{3}}{2},-P_{1})}{(\frac{\sqrt{3} M_{2}+M_{3}}{2},\frac{-M_{2}+\sqrt{3} M_{3}}{2},-M_{1})}
}
\MOOJointEndTable

\MOOJointTable{Wyckoff MOOs and tensorial forms for \mbox{\texttt{189.1.2.3.L}}, \mbox{\texttt{190.1.2.3.L}}}{tab:magnetic-orientation-148,tab:moo-responses-148}
\MOOJointClass{2}{a}{\(G_{a}=\bigl\{\)\(\{E\mathbin{\Vert} E\}\),\allowbreak{} \(\{E\mathbin{\Vert} C_{3}^{+}\}\),\allowbreak{} \(\{E\mathbin{\Vert} C_{3}^{-}\}\),\allowbreak{} \(\{\Theta\mathbin{\Vert} \sigma_{z}\}\),\allowbreak{} \(\{\Theta\mathbin{\Vert} S_{3}^{+}\}\),\allowbreak{} \(\{\Theta\mathbin{\Vert} S_{3}^{-}\}\),\allowbreak{} \(\{C_{2\perp}\Theta\mathbin{\Vert} C_{23}^{''}\}\),\allowbreak{} \(\{C_{2\perp}\Theta\mathbin{\Vert} C_{2y}\}\),\allowbreak{} \(\{C_{2\perp}\Theta\mathbin{\Vert} C_{22}^{''}\}\),\allowbreak{} \(\{C_{2\perp}\mathbin{\Vert} \sigma_{d3}\}\),\allowbreak{} \(\{C_{2\perp}\mathbin{\Vert} \sigma_{x}\}\),\allowbreak{} \(\{C_{2\perp}\mathbin{\Vert} \sigma_{d2}\}\)\(\bigr\}\)}{
  \MOOJointRow{\{E\mathbin{\Vert} E\}}{(0,0,1)}{0}{0}{(0,0,0)}{(0,0,0)}
  \MOOJointRow{\{E\mathbin{\Vert} C_{23}^{''}\}}{(0,0,-1)}{0}{0}{(0,0,0)}{(0,0,0)}
}
\MOOJointClass{6}{b}{\(G_{b}=\bigl\{\)\(\{E\mathbin{\Vert} E\}\),\allowbreak{} \(\{E\mathbin{\Vert} C_{23}^{''}\}\),\allowbreak{} \(\{C_{2\perp}\mathbin{\Vert} \sigma_{z}\}\),\allowbreak{} \(\{C_{2\perp}\mathbin{\Vert} \sigma_{d3}\}\)\(\bigr\}\)}{
  \MOOJointRow{\{E\mathbin{\Vert} E\}}{(\sqrt{3},-1,0)}{0}{0}{(-\sqrt{3} P_{1},P_{1},0)}{(0,0,0)}
  \MOOJointRow{\{E\mathbin{\Vert} C_{3}^{+}\}}{(0,2,0)}{0}{0}{(0,-2 P_{1},0)}{(0,0,0)}
  \MOOJointRow{\{E\mathbin{\Vert} C_{3}^{-}\}}{(-\sqrt{3},-1,0)}{0}{0}{(\sqrt{3} P_{1},P_{1},0)}{(0,0,0)}
  \MOOJointRow{\{\Theta\mathbin{\Vert} \sigma_{z}\}}{(-\sqrt{3},1,0)}{0}{0}{(-\sqrt{3} P_{1},P_{1},0)}{(0,0,0)}
  \MOOJointRow{\{\Theta\mathbin{\Vert} S_{3}^{+}\}}{(0,-2,0)}{0}{0}{(0,-2 P_{1},0)}{(0,0,0)}
  \MOOJointRow{\{\Theta\mathbin{\Vert} S_{3}^{-}\}}{(\sqrt{3},1,0)}{0}{0}{(\sqrt{3} P_{1},P_{1},0)}{(0,0,0)}
}
\MOOJointClass{6}{c}{\(G_{c}=\bigl\{\)\(\{E\mathbin{\Vert} E\}\),\allowbreak{} \(\{\Theta\mathbin{\Vert} \sigma_{d3}\}\),\allowbreak{} \(\{C_{2\perp}\Theta\mathbin{\Vert} C_{23}^{''}\}\),\allowbreak{} \(\{C_{2\perp}\mathbin{\Vert} \sigma_{z}\}\)\(\bigr\}\)}{
  \MOOJointRow{\{E\mathbin{\Vert} E\}}{(1,\sqrt{3},0)}{0}{0}{(-\sqrt{3} P_{1},P_{1},0)}{(0,0,M_{1})}
  \MOOJointRow{\{E\mathbin{\Vert} C_{3}^{+}\}}{(-2,0,0)}{0}{0}{(0,-2 P_{1},0)}{(0,0,M_{1})}
  \MOOJointRow{\{E\mathbin{\Vert} C_{3}^{-}\}}{(1,-\sqrt{3},0)}{0}{0}{(\sqrt{3} P_{1},P_{1},0)}{(0,0,M_{1})}
  \MOOJointRow{\{E\mathbin{\Vert} C_{23}^{''}\}}{(-1,-\sqrt{3},0)}{0}{0}{(-\sqrt{3} P_{1},P_{1},0)}{(0,0,-M_{1})}
  \MOOJointRow{\{E\mathbin{\Vert} C_{2y}\}}{(-1,\sqrt{3},0)}{0}{0}{(\sqrt{3} P_{1},P_{1},0)}{(0,0,-M_{1})}
  \MOOJointRow{\{E\mathbin{\Vert} C_{22}^{''}\}}{(2,0,0)}{0}{0}{(0,-2 P_{1},0)}{(0,0,-M_{1})}
}
\MOOJointClass{12}{d}{\(G_{d}=\bigl\{\)\(\{E\mathbin{\Vert} E\}\),\allowbreak{} \(\{C_{2\perp}\Theta\mathbin{\Vert} C_{23}^{''}\}\)\(\bigr\}\)}{
  \MOOJointRow{\{E\mathbin{\Vert} E\}}{(n_{x},\sqrt{3} n_{x},n_{z})}{A}{0}{(-\sqrt{3} P_{1},P_{1},0)}{(\frac{M_{2}}{\sqrt{3}},M_{2},M_{1})}
  \MOOJointRow{\{E\mathbin{\Vert} C_{3}^{+}\}}{(-2 n_{x},0,n_{z})}{A}{0}{(0,-2 P_{1},0)}{(\frac{-2 M_{2}}{\sqrt{3}},0,M_{1})}
  \MOOJointRow{\{E\mathbin{\Vert} C_{3}^{-}\}}{(n_{x},-\sqrt{3} n_{x},n_{z})}{A}{0}{(\sqrt{3} P_{1},P_{1},0)}{(\frac{M_{2}}{\sqrt{3}},-M_{2},M_{1})}
  \MOOJointRow{\{E\mathbin{\Vert} C_{23}^{''}\}}{(-n_{x},-\sqrt{3} n_{x},-n_{z})}{A}{0}{(-\sqrt{3} P_{1},P_{1},0)}{(-\frac{M_{2}}{\sqrt{3}},-M_{2},-M_{1})}
  \MOOJointRow{\{E\mathbin{\Vert} C_{2y}\}}{(-n_{x},\sqrt{3} n_{x},-n_{z})}{A}{0}{(\sqrt{3} P_{1},P_{1},0)}{(-\frac{M_{2}}{\sqrt{3}},M_{2},-M_{1})}
  \MOOJointRow{\{E\mathbin{\Vert} C_{22}^{''}\}}{(2 n_{x},0,-n_{z})}{A}{0}{(0,-2 P_{1},0)}{(\frac{2 M_{2}}{\sqrt{3}},0,-M_{1})}
  \MOOJointRow{\{\Theta\mathbin{\Vert} \sigma_{z}\}}{(-n_{x},-\sqrt{3} n_{x},n_{z})}{-A}{0}{(-\sqrt{3} P_{1},P_{1},0)}{(\frac{M_{2}}{\sqrt{3}},M_{2},-M_{1})}
  \MOOJointRow{\{\Theta\mathbin{\Vert} S_{3}^{+}\}}{(2 n_{x},0,n_{z})}{-A}{0}{(0,-2 P_{1},0)}{(\frac{-2 M_{2}}{\sqrt{3}},0,-M_{1})}
  \MOOJointRow{\{\Theta\mathbin{\Vert} S_{3}^{-}\}}{(-n_{x},\sqrt{3} n_{x},n_{z})}{-A}{0}{(\sqrt{3} P_{1},P_{1},0)}{(\frac{M_{2}}{\sqrt{3}},-M_{2},-M_{1})}
  \MOOJointRow{\{\Theta\mathbin{\Vert} \sigma_{d3}\}}{(n_{x},\sqrt{3} n_{x},-n_{z})}{-A}{0}{(-\sqrt{3} P_{1},P_{1},0)}{(-\frac{M_{2}}{\sqrt{3}},-M_{2},M_{1})}
  \MOOJointRow{\{\Theta\mathbin{\Vert} \sigma_{x}\}}{(n_{x},-\sqrt{3} n_{x},-n_{z})}{-A}{0}{(\sqrt{3} P_{1},P_{1},0)}{(-\frac{M_{2}}{\sqrt{3}},M_{2},M_{1})}
  \MOOJointRow{\{\Theta\mathbin{\Vert} \sigma_{d2}\}}{(-2 n_{x},0,-n_{z})}{-A}{0}{(0,-2 P_{1},0)}{(\frac{2 M_{2}}{\sqrt{3}},0,M_{1})}
}
\MOOJointClass{12}{e}{\(G_{e}=\bigl\{\)\(\{E\mathbin{\Vert} E\}\),\allowbreak{} \(\{C_{2\perp}\mathbin{\Vert} \sigma_{z}\}\)\(\bigr\}\)}{
  \MOOJointRow{\{E\mathbin{\Vert} E\}}{(n_{x},n_{y},0)}{0}{0}{(P_{2},P_{1},0)}{(0,0,M_{1})}
  \MOOJointRow{\{E\mathbin{\Vert} C_{3}^{+}\}}{(\frac{-n_{x}-\sqrt{3} n_{y}}{2},\frac{\sqrt{3} n_{x}-n_{y}}{2},0)}{0}{0}{(\frac{-\sqrt{3} P_{1}-P_{2}}{2},\frac{-P_{1}+\sqrt{3} P_{2}}{2},0)}{(0,0,M_{1})}
  \MOOJointRow{\{E\mathbin{\Vert} C_{3}^{-}\}}{(\frac{-n_{x}+\sqrt{3} n_{y}}{2},\frac{-\sqrt{3} n_{x}-n_{y}}{2},0)}{0}{0}{(\frac{\sqrt{3} P_{1}-P_{2}}{2},\frac{-P_{1}-\sqrt{3} P_{2}}{2},0)}{(0,0,M_{1})}
  \MOOJointRow{\{E\mathbin{\Vert} C_{23}^{''}\}}{(\frac{n_{x}-\sqrt{3} n_{y}}{2},\frac{-\sqrt{3} n_{x}-n_{y}}{2},0)}{0}{0}{(\frac{-\sqrt{3} P_{1}+P_{2}}{2},\frac{-P_{1}-\sqrt{3} P_{2}}{2},0)}{(0,0,-M_{1})}
  \MOOJointRow{\{E\mathbin{\Vert} C_{2y}\}}{(-n_{x},n_{y},0)}{0}{0}{(-P_{2},P_{1},0)}{(0,0,-M_{1})}
  \MOOJointRow{\{E\mathbin{\Vert} C_{22}^{''}\}}{(\frac{n_{x}+\sqrt{3} n_{y}}{2},\frac{\sqrt{3} n_{x}-n_{y}}{2},0)}{0}{0}{(\frac{\sqrt{3} P_{1}+P_{2}}{2},\frac{-P_{1}+\sqrt{3} P_{2}}{2},0)}{(0,0,-M_{1})}
  \MOOJointRow{\{\Theta\mathbin{\Vert} \sigma_{z}\}}{(-n_{x},-n_{y},0)}{0}{0}{(P_{2},P_{1},0)}{(0,0,-M_{1})}
  \MOOJointRow{\{\Theta\mathbin{\Vert} S_{3}^{+}\}}{(\frac{n_{x}+\sqrt{3} n_{y}}{2},\frac{-\sqrt{3} n_{x}+n_{y}}{2},0)}{0}{0}{(\frac{-\sqrt{3} P_{1}-P_{2}}{2},\frac{-P_{1}+\sqrt{3} P_{2}}{2},0)}{(0,0,-M_{1})}
  \MOOJointRow{\{\Theta\mathbin{\Vert} S_{3}^{-}\}}{(\frac{n_{x}-\sqrt{3} n_{y}}{2},\frac{\sqrt{3} n_{x}+n_{y}}{2},0)}{0}{0}{(\frac{\sqrt{3} P_{1}-P_{2}}{2},\frac{-P_{1}-\sqrt{3} P_{2}}{2},0)}{(0,0,-M_{1})}
  \MOOJointRow{\{\Theta\mathbin{\Vert} \sigma_{d3}\}}{(\frac{-n_{x}+\sqrt{3} n_{y}}{2},\frac{\sqrt{3} n_{x}+n_{y}}{2},0)}{0}{0}{(\frac{-\sqrt{3} P_{1}+P_{2}}{2},\frac{-P_{1}-\sqrt{3} P_{2}}{2},0)}{(0,0,M_{1})}
  \MOOJointRow{\{\Theta\mathbin{\Vert} \sigma_{x}\}}{(n_{x},-n_{y},0)}{0}{0}{(-P_{2},P_{1},0)}{(0,0,M_{1})}
  \MOOJointRow{\{\Theta\mathbin{\Vert} \sigma_{d2}\}}{(\frac{-n_{x}-\sqrt{3} n_{y}}{2},\frac{-\sqrt{3} n_{x}+n_{y}}{2},0)}{0}{0}{(\frac{\sqrt{3} P_{1}+P_{2}}{2},\frac{-P_{1}+\sqrt{3} P_{2}}{2},0)}{(0,0,M_{1})}
}
\MOOJointClass{12}{f}{\(G_{f}=\bigl\{\)\(\{E\mathbin{\Vert} E\}\),\allowbreak{} \(\{C_{2\perp}\mathbin{\Vert} \sigma_{d3}\}\)\(\bigr\}\)}{
  \MOOJointRow{\{E\mathbin{\Vert} E\}}{(\sqrt{3} n_{x},-n_{x},n_{z})}{0}{0}{(-\sqrt{3} P_{2},P_{2},P_{1})}{(\frac{M_{1}}{\sqrt{3}},M_{1},0)}
  \MOOJointRow{\{E\mathbin{\Vert} C_{3}^{+}\}}{(0,2 n_{x},n_{z})}{0}{0}{(0,-2 P_{2},P_{1})}{(\frac{-2 M_{1}}{\sqrt{3}},0,0)}
  \MOOJointRow{\{E\mathbin{\Vert} C_{3}^{-}\}}{(-\sqrt{3} n_{x},-n_{x},n_{z})}{0}{0}{(\sqrt{3} P_{2},P_{2},P_{1})}{(\frac{M_{1}}{\sqrt{3}},-M_{1},0)}
  \MOOJointRow{\{E\mathbin{\Vert} C_{23}^{''}\}}{(\sqrt{3} n_{x},-n_{x},-n_{z})}{0}{0}{(-\sqrt{3} P_{2},P_{2},-P_{1})}{(-\frac{M_{1}}{\sqrt{3}},-M_{1},0)}
  \MOOJointRow{\{E\mathbin{\Vert} C_{2y}\}}{(-\sqrt{3} n_{x},-n_{x},-n_{z})}{0}{0}{(\sqrt{3} P_{2},P_{2},-P_{1})}{(-\frac{M_{1}}{\sqrt{3}},M_{1},0)}
  \MOOJointRow{\{E\mathbin{\Vert} C_{22}^{''}\}}{(0,2 n_{x},-n_{z})}{0}{0}{(0,-2 P_{2},-P_{1})}{(\frac{2 M_{1}}{\sqrt{3}},0,0)}
  \MOOJointRow{\{\Theta\mathbin{\Vert} \sigma_{z}\}}{(-\sqrt{3} n_{x},n_{x},n_{z})}{0}{0}{(-\sqrt{3} P_{2},P_{2},-P_{1})}{(\frac{M_{1}}{\sqrt{3}},M_{1},0)}
  \MOOJointRow{\{\Theta\mathbin{\Vert} S_{3}^{+}\}}{(0,-2 n_{x},n_{z})}{0}{0}{(0,-2 P_{2},-P_{1})}{(\frac{-2 M_{1}}{\sqrt{3}},0,0)}
  \MOOJointRow{\{\Theta\mathbin{\Vert} S_{3}^{-}\}}{(\sqrt{3} n_{x},n_{x},n_{z})}{0}{0}{(\sqrt{3} P_{2},P_{2},-P_{1})}{(\frac{M_{1}}{\sqrt{3}},-M_{1},0)}
  \MOOJointRow{\{\Theta\mathbin{\Vert} \sigma_{d3}\}}{(-\sqrt{3} n_{x},n_{x},-n_{z})}{0}{0}{(-\sqrt{3} P_{2},P_{2},P_{1})}{(-\frac{M_{1}}{\sqrt{3}},-M_{1},0)}
  \MOOJointRow{\{\Theta\mathbin{\Vert} \sigma_{x}\}}{(\sqrt{3} n_{x},n_{x},-n_{z})}{0}{0}{(\sqrt{3} P_{2},P_{2},P_{1})}{(-\frac{M_{1}}{\sqrt{3}},M_{1},0)}
  \MOOJointRow{\{\Theta\mathbin{\Vert} \sigma_{d2}\}}{(0,-2 n_{x},-n_{z})}{0}{0}{(0,-2 P_{2},P_{1})}{(\frac{2 M_{1}}{\sqrt{3}},0,0)}
}
\MOOJointClass{24}{g}{\(G_{g}=\bigl\{\)\(\{E\mathbin{\Vert} E\}\)\(\bigr\}\)}{
  \MOOJointRow{\{E\mathbin{\Vert} E\}}{(n_{x},n_{y},n_{z})}{A}{B}{(P_{3},P_{2},P_{1})}{(M_{3},M_{2},M_{1})}
  \MOOJointRow{\{E\mathbin{\Vert} C_{3}^{+}\}}{(\frac{-n_{x}-\sqrt{3} n_{y}}{2},\frac{\sqrt{3} n_{x}-n_{y}}{2},n_{z})}{A}{B}{(\frac{-\sqrt{3} P_{2}-P_{3}}{2},\frac{-P_{2}+\sqrt{3} P_{3}}{2},P_{1})}{(\frac{-\sqrt{3} M_{2}-M_{3}}{2},\frac{-M_{2}+\sqrt{3} M_{3}}{2},M_{1})}
  \MOOJointRow{\{E\mathbin{\Vert} C_{3}^{-}\}}{(\frac{-n_{x}+\sqrt{3} n_{y}}{2},\frac{-\sqrt{3} n_{x}-n_{y}}{2},n_{z})}{A}{B}{(\frac{\sqrt{3} P_{2}-P_{3}}{2},\frac{-P_{2}-\sqrt{3} P_{3}}{2},P_{1})}{(\frac{\sqrt{3} M_{2}-M_{3}}{2},\frac{-M_{2}-\sqrt{3} M_{3}}{2},M_{1})}
  \MOOJointRow{\{E\mathbin{\Vert} C_{23}^{''}\}}{(\frac{n_{x}-\sqrt{3} n_{y}}{2},\frac{-\sqrt{3} n_{x}-n_{y}}{2},-n_{z})}{A}{B}{(\frac{-\sqrt{3} P_{2}+P_{3}}{2},\frac{-P_{2}-\sqrt{3} P_{3}}{2},-P_{1})}{(\frac{-\sqrt{3} M_{2}+M_{3}}{2},\frac{-M_{2}-\sqrt{3} M_{3}}{2},-M_{1})}
  \MOOJointRow{\{E\mathbin{\Vert} C_{2y}\}}{(-n_{x},n_{y},-n_{z})}{A}{B}{(-P_{3},P_{2},-P_{1})}{(-M_{3},M_{2},-M_{1})}
  \MOOJointRow{\{E\mathbin{\Vert} C_{22}^{''}\}}{(\frac{n_{x}+\sqrt{3} n_{y}}{2},\frac{\sqrt{3} n_{x}-n_{y}}{2},-n_{z})}{A}{B}{(\frac{\sqrt{3} P_{2}+P_{3}}{2},\frac{-P_{2}+\sqrt{3} P_{3}}{2},-P_{1})}{(\frac{\sqrt{3} M_{2}+M_{3}}{2},\frac{-M_{2}+\sqrt{3} M_{3}}{2},-M_{1})}
  \MOOJointRow{\{\Theta\mathbin{\Vert} \sigma_{z}\}}{(-n_{x},-n_{y},n_{z})}{-A}{B}{(P_{3},P_{2},-P_{1})}{(M_{3},M_{2},-M_{1})}
  \MOOJointRow{\{\Theta\mathbin{\Vert} S_{3}^{+}\}}{(\frac{n_{x}+\sqrt{3} n_{y}}{2},\frac{-\sqrt{3} n_{x}+n_{y}}{2},n_{z})}{-A}{B}{(\frac{-\sqrt{3} P_{2}-P_{3}}{2},\frac{-P_{2}+\sqrt{3} P_{3}}{2},-P_{1})}{(\frac{-\sqrt{3} M_{2}-M_{3}}{2},\frac{-M_{2}+\sqrt{3} M_{3}}{2},-M_{1})}
  \MOOJointRow{\{\Theta\mathbin{\Vert} S_{3}^{-}\}}{(\frac{n_{x}-\sqrt{3} n_{y}}{2},\frac{\sqrt{3} n_{x}+n_{y}}{2},n_{z})}{-A}{B}{(\frac{\sqrt{3} P_{2}-P_{3}}{2},\frac{-P_{2}-\sqrt{3} P_{3}}{2},-P_{1})}{(\frac{\sqrt{3} M_{2}-M_{3}}{2},\frac{-M_{2}-\sqrt{3} M_{3}}{2},-M_{1})}
  \MOOJointRow{\{\Theta\mathbin{\Vert} \sigma_{d3}\}}{(\frac{-n_{x}+\sqrt{3} n_{y}}{2},\frac{\sqrt{3} n_{x}+n_{y}}{2},-n_{z})}{-A}{B}{(\frac{-\sqrt{3} P_{2}+P_{3}}{2},\frac{-P_{2}-\sqrt{3} P_{3}}{2},P_{1})}{(\frac{-\sqrt{3} M_{2}+M_{3}}{2},\frac{-M_{2}-\sqrt{3} M_{3}}{2},M_{1})}
  \MOOJointRow{\{\Theta\mathbin{\Vert} \sigma_{x}\}}{(n_{x},-n_{y},-n_{z})}{-A}{B}{(-P_{3},P_{2},P_{1})}{(-M_{3},M_{2},M_{1})}
  \MOOJointRow{\{\Theta\mathbin{\Vert} \sigma_{d2}\}}{(\frac{-n_{x}-\sqrt{3} n_{y}}{2},\frac{-\sqrt{3} n_{x}+n_{y}}{2},-n_{z})}{-A}{B}{(\frac{\sqrt{3} P_{2}+P_{3}}{2},\frac{-P_{2}+\sqrt{3} P_{3}}{2},P_{1})}{(\frac{\sqrt{3} M_{2}+M_{3}}{2},\frac{-M_{2}+\sqrt{3} M_{3}}{2},M_{1})}
  \MOOJointRow{\{C_{2\perp}\Theta\mathbin{\Vert} E\}}{(-n_{x},-n_{y},-n_{z})}{A}{-B}{(P_{3},P_{2},P_{1})}{(-M_{3},-M_{2},-M_{1})}
  \MOOJointRow{\{C_{2\perp}\Theta\mathbin{\Vert} C_{3}^{+}\}}{(\frac{n_{x}+\sqrt{3} n_{y}}{2},\frac{-\sqrt{3} n_{x}+n_{y}}{2},-n_{z})}{A}{-B}{(\frac{-\sqrt{3} P_{2}-P_{3}}{2},\frac{-P_{2}+\sqrt{3} P_{3}}{2},P_{1})}{(\frac{\sqrt{3} M_{2}+M_{3}}{2},\frac{M_{2}-\sqrt{3} M_{3}}{2},-M_{1})}
  \MOOJointRow{\{C_{2\perp}\Theta\mathbin{\Vert} C_{3}^{-}\}}{(\frac{n_{x}-\sqrt{3} n_{y}}{2},\frac{\sqrt{3} n_{x}+n_{y}}{2},-n_{z})}{A}{-B}{(\frac{\sqrt{3} P_{2}-P_{3}}{2},\frac{-P_{2}-\sqrt{3} P_{3}}{2},P_{1})}{(\frac{-\sqrt{3} M_{2}+M_{3}}{2},\frac{M_{2}+\sqrt{3} M_{3}}{2},-M_{1})}
  \MOOJointRow{\{C_{2\perp}\Theta\mathbin{\Vert} C_{23}^{''}\}}{(\frac{-n_{x}+\sqrt{3} n_{y}}{2},\frac{\sqrt{3} n_{x}+n_{y}}{2},n_{z})}{A}{-B}{(\frac{-\sqrt{3} P_{2}+P_{3}}{2},\frac{-P_{2}-\sqrt{3} P_{3}}{2},-P_{1})}{(\frac{\sqrt{3} M_{2}-M_{3}}{2},\frac{M_{2}+\sqrt{3} M_{3}}{2},M_{1})}
  \MOOJointRow{\{C_{2\perp}\Theta\mathbin{\Vert} C_{2y}\}}{(n_{x},-n_{y},n_{z})}{A}{-B}{(-P_{3},P_{2},-P_{1})}{(M_{3},-M_{2},M_{1})}
  \MOOJointRow{\{C_{2\perp}\Theta\mathbin{\Vert} C_{22}^{''}\}}{(\frac{-n_{x}-\sqrt{3} n_{y}}{2},\frac{-\sqrt{3} n_{x}+n_{y}}{2},n_{z})}{A}{-B}{(\frac{\sqrt{3} P_{2}+P_{3}}{2},\frac{-P_{2}+\sqrt{3} P_{3}}{2},-P_{1})}{(\frac{-\sqrt{3} M_{2}-M_{3}}{2},\frac{M_{2}-\sqrt{3} M_{3}}{2},M_{1})}
  \MOOJointRow{\{C_{2\perp}\mathbin{\Vert} \sigma_{z}\}}{(n_{x},n_{y},-n_{z})}{-A}{-B}{(P_{3},P_{2},-P_{1})}{(-M_{3},-M_{2},M_{1})}
  \MOOJointRow{\{C_{2\perp}\mathbin{\Vert} S_{3}^{+}\}}{(\frac{-n_{x}-\sqrt{3} n_{y}}{2},\frac{\sqrt{3} n_{x}-n_{y}}{2},-n_{z})}{-A}{-B}{(\frac{-\sqrt{3} P_{2}-P_{3}}{2},\frac{-P_{2}+\sqrt{3} P_{3}}{2},-P_{1})}{(\frac{\sqrt{3} M_{2}+M_{3}}{2},\frac{M_{2}-\sqrt{3} M_{3}}{2},M_{1})}
  \MOOJointRow{\{C_{2\perp}\mathbin{\Vert} S_{3}^{-}\}}{(\frac{-n_{x}+\sqrt{3} n_{y}}{2},\frac{-\sqrt{3} n_{x}-n_{y}}{2},-n_{z})}{-A}{-B}{(\frac{\sqrt{3} P_{2}-P_{3}}{2},\frac{-P_{2}-\sqrt{3} P_{3}}{2},-P_{1})}{(\frac{-\sqrt{3} M_{2}+M_{3}}{2},\frac{M_{2}+\sqrt{3} M_{3}}{2},M_{1})}
  \MOOJointRow{\{C_{2\perp}\mathbin{\Vert} \sigma_{d3}\}}{(\frac{n_{x}-\sqrt{3} n_{y}}{2},\frac{-\sqrt{3} n_{x}-n_{y}}{2},n_{z})}{-A}{-B}{(\frac{-\sqrt{3} P_{2}+P_{3}}{2},\frac{-P_{2}-\sqrt{3} P_{3}}{2},P_{1})}{(\frac{\sqrt{3} M_{2}-M_{3}}{2},\frac{M_{2}+\sqrt{3} M_{3}}{2},-M_{1})}
  \MOOJointRow{\{C_{2\perp}\mathbin{\Vert} \sigma_{x}\}}{(-n_{x},n_{y},n_{z})}{-A}{-B}{(-P_{3},P_{2},P_{1})}{(M_{3},-M_{2},-M_{1})}
  \MOOJointRow{\{C_{2\perp}\mathbin{\Vert} \sigma_{d2}\}}{(\frac{n_{x}+\sqrt{3} n_{y}}{2},\frac{\sqrt{3} n_{x}-n_{y}}{2},n_{z})}{-A}{-B}{(\frac{\sqrt{3} P_{2}+P_{3}}{2},\frac{-P_{2}+\sqrt{3} P_{3}}{2},P_{1})}{(\frac{-\sqrt{3} M_{2}-M_{3}}{2},\frac{M_{2}-\sqrt{3} M_{3}}{2},-M_{1})}
}
\MOOJointEndTable

\MOOJointTable{Wyckoff MOOs and tensorial forms for \mbox{\texttt{189.2.1.1.L}}, \mbox{\texttt{189.2.1.2.L}}}{tab:magnetic-orientation-149,tab:moo-responses-149}
\MOOJointClass{2}{a}{\(G_{a}=\bigl\{\)\(\{E\mathbin{\Vert} E\}\),\allowbreak{} \(\{E\mathbin{\Vert} C_{3}^{+}\}\),\allowbreak{} \(\{E\mathbin{\Vert} C_{3}^{-}\}\),\allowbreak{} \(\{E\mathbin{\Vert} \sigma_{z}\}\),\allowbreak{} \(\{E\mathbin{\Vert} S_{3}^{+}\}\),\allowbreak{} \(\{E\mathbin{\Vert} S_{3}^{-}\}\),\allowbreak{} \(\{\Theta\mathbin{\Vert} E\}\),\allowbreak{} \(\{\Theta\mathbin{\Vert} C_{3}^{+}\}\),\allowbreak{} \(\{\Theta\mathbin{\Vert} C_{3}^{-}\}\),\allowbreak{} \(\{\Theta\mathbin{\Vert} \sigma_{z}\}\),\allowbreak{} \(\{\Theta\mathbin{\Vert} S_{3}^{+}\}\),\allowbreak{} \(\{\Theta\mathbin{\Vert} S_{3}^{-}\}\),\allowbreak{} \(\{C_{2\perp}\Theta\mathbin{\Vert} C_{23}^{''}\}\),\allowbreak{} \(\{C_{2\perp}\Theta\mathbin{\Vert} C_{2y}\}\),\allowbreak{} \(\{C_{2\perp}\Theta\mathbin{\Vert} C_{22}^{''}\}\),\allowbreak{} \(\{C_{2\perp}\Theta\mathbin{\Vert} \sigma_{d3}\}\),\allowbreak{} \(\{C_{2\perp}\Theta\mathbin{\Vert} \sigma_{x}\}\),\allowbreak{} \(\{C_{2\perp}\Theta\mathbin{\Vert} \sigma_{d2}\}\),\allowbreak{} \(\{C_{2\perp}\mathbin{\Vert} C_{23}^{''}\}\),\allowbreak{} \(\{C_{2\perp}\mathbin{\Vert} C_{2y}\}\),\allowbreak{} \(\{C_{2\perp}\mathbin{\Vert} C_{22}^{''}\}\),\allowbreak{} \(\{C_{2\perp}\mathbin{\Vert} \sigma_{d3}\}\),\allowbreak{} \(\{C_{2\perp}\mathbin{\Vert} \sigma_{x}\}\),\allowbreak{} \(\{C_{2\perp}\mathbin{\Vert} \sigma_{d2}\}\)\(\bigr\}\)}{
  \MOOJointRow{\{E\mathbin{\Vert} E\}}{(0,0,1)}{0}{0}{(0,0,0)}{(0,0,0)}
  \MOOJointRow{\{E\mathbin{\Vert} C_{23}^{''}\}}{(0,0,-1)}{0}{0}{(0,0,0)}{(0,0,0)}
}
\MOOJointClass{6}{b}{\(G_{b}=\bigl\{\)\(\{E\mathbin{\Vert} E\}\),\allowbreak{} \(\{E\mathbin{\Vert} C_{23}^{''}\}\),\allowbreak{} \(\{\Theta\mathbin{\Vert} E\}\),\allowbreak{} \(\{\Theta\mathbin{\Vert} C_{23}^{''}\}\),\allowbreak{} \(\{C_{2\perp}\Theta\mathbin{\Vert} \sigma_{z}\}\),\allowbreak{} \(\{C_{2\perp}\Theta\mathbin{\Vert} \sigma_{d3}\}\),\allowbreak{} \(\{C_{2\perp}\mathbin{\Vert} \sigma_{z}\}\),\allowbreak{} \(\{C_{2\perp}\mathbin{\Vert} \sigma_{d3}\}\)\(\bigr\}\)}{
  \MOOJointRow{\{E\mathbin{\Vert} E\}}{(\sqrt{3},-1,0)}{0}{0}{(-\sqrt{3} P_{1},P_{1},0)}{(0,0,0)}
  \MOOJointRow{\{E\mathbin{\Vert} C_{3}^{+}\}}{(0,2,0)}{0}{0}{(0,-2 P_{1},0)}{(0,0,0)}
  \MOOJointRow{\{E\mathbin{\Vert} C_{3}^{-}\}}{(-\sqrt{3},-1,0)}{0}{0}{(\sqrt{3} P_{1},P_{1},0)}{(0,0,0)}
  \MOOJointRow{\{E\mathbin{\Vert} \sigma_{z}\}}{(-\sqrt{3},1,0)}{0}{0}{(-\sqrt{3} P_{1},P_{1},0)}{(0,0,0)}
  \MOOJointRow{\{E\mathbin{\Vert} S_{3}^{+}\}}{(0,-2,0)}{0}{0}{(0,-2 P_{1},0)}{(0,0,0)}
  \MOOJointRow{\{E\mathbin{\Vert} S_{3}^{-}\}}{(\sqrt{3},1,0)}{0}{0}{(\sqrt{3} P_{1},P_{1},0)}{(0,0,0)}
}
\MOOJointClass{6}{c}{\(G_{c}=\bigl\{\)\(\{E\mathbin{\Vert} E\}\),\allowbreak{} \(\{E\mathbin{\Vert} \sigma_{d3}\}\),\allowbreak{} \(\{\Theta\mathbin{\Vert} E\}\),\allowbreak{} \(\{\Theta\mathbin{\Vert} \sigma_{d3}\}\),\allowbreak{} \(\{C_{2\perp}\Theta\mathbin{\Vert} \sigma_{z}\}\),\allowbreak{} \(\{C_{2\perp}\Theta\mathbin{\Vert} C_{23}^{''}\}\),\allowbreak{} \(\{C_{2\perp}\mathbin{\Vert} \sigma_{z}\}\),\allowbreak{} \(\{C_{2\perp}\mathbin{\Vert} C_{23}^{''}\}\)\(\bigr\}\)}{
  \MOOJointRow{\{E\mathbin{\Vert} E\}}{(1,\sqrt{3},0)}{0}{0}{(-\sqrt{3} P_{1},P_{1},0)}{(0,0,0)}
  \MOOJointRow{\{E\mathbin{\Vert} C_{3}^{+}\}}{(-2,0,0)}{0}{0}{(0,-2 P_{1},0)}{(0,0,0)}
  \MOOJointRow{\{E\mathbin{\Vert} C_{3}^{-}\}}{(1,-\sqrt{3},0)}{0}{0}{(\sqrt{3} P_{1},P_{1},0)}{(0,0,0)}
  \MOOJointRow{\{E\mathbin{\Vert} \sigma_{z}\}}{(-1,-\sqrt{3},0)}{0}{0}{(-\sqrt{3} P_{1},P_{1},0)}{(0,0,0)}
  \MOOJointRow{\{E\mathbin{\Vert} S_{3}^{+}\}}{(2,0,0)}{0}{0}{(0,-2 P_{1},0)}{(0,0,0)}
  \MOOJointRow{\{E\mathbin{\Vert} S_{3}^{-}\}}{(-1,\sqrt{3},0)}{0}{0}{(\sqrt{3} P_{1},P_{1},0)}{(0,0,0)}
}
\MOOJointClass{12}{d}{\(G_{d}=\bigl\{\)\(\{E\mathbin{\Vert} E\}\),\allowbreak{} \(\{\Theta\mathbin{\Vert} E\}\),\allowbreak{} \(\{C_{2\perp}\Theta\mathbin{\Vert} C_{23}^{''}\}\),\allowbreak{} \(\{C_{2\perp}\mathbin{\Vert} C_{23}^{''}\}\)\(\bigr\}\)}{
  \MOOJointRow{\{E\mathbin{\Vert} E\}}{(n_{x},\sqrt{3} n_{x},n_{z})}{A}{0}{(-\sqrt{3} P_{1},P_{1},0)}{(0,0,0)}
  \MOOJointRow{\{E\mathbin{\Vert} C_{3}^{+}\}}{(-2 n_{x},0,n_{z})}{A}{0}{(0,-2 P_{1},0)}{(0,0,0)}
  \MOOJointRow{\{E\mathbin{\Vert} C_{3}^{-}\}}{(n_{x},-\sqrt{3} n_{x},n_{z})}{A}{0}{(\sqrt{3} P_{1},P_{1},0)}{(0,0,0)}
  \MOOJointRow{\{E\mathbin{\Vert} \sigma_{z}\}}{(-n_{x},-\sqrt{3} n_{x},n_{z})}{-A}{0}{(-\sqrt{3} P_{1},P_{1},0)}{(0,0,0)}
  \MOOJointRow{\{E\mathbin{\Vert} S_{3}^{+}\}}{(2 n_{x},0,n_{z})}{-A}{0}{(0,-2 P_{1},0)}{(0,0,0)}
  \MOOJointRow{\{E\mathbin{\Vert} S_{3}^{-}\}}{(-n_{x},\sqrt{3} n_{x},n_{z})}{-A}{0}{(\sqrt{3} P_{1},P_{1},0)}{(0,0,0)}
  \MOOJointRow{\{E\mathbin{\Vert} C_{23}^{''}\}}{(-n_{x},-\sqrt{3} n_{x},-n_{z})}{A}{0}{(-\sqrt{3} P_{1},P_{1},0)}{(0,0,0)}
  \MOOJointRow{\{E\mathbin{\Vert} C_{2y}\}}{(-n_{x},\sqrt{3} n_{x},-n_{z})}{A}{0}{(\sqrt{3} P_{1},P_{1},0)}{(0,0,0)}
  \MOOJointRow{\{E\mathbin{\Vert} C_{22}^{''}\}}{(2 n_{x},0,-n_{z})}{A}{0}{(0,-2 P_{1},0)}{(0,0,0)}
  \MOOJointRow{\{E\mathbin{\Vert} \sigma_{d3}\}}{(n_{x},\sqrt{3} n_{x},-n_{z})}{-A}{0}{(-\sqrt{3} P_{1},P_{1},0)}{(0,0,0)}
  \MOOJointRow{\{E\mathbin{\Vert} \sigma_{x}\}}{(n_{x},-\sqrt{3} n_{x},-n_{z})}{-A}{0}{(\sqrt{3} P_{1},P_{1},0)}{(0,0,0)}
  \MOOJointRow{\{E\mathbin{\Vert} \sigma_{d2}\}}{(-2 n_{x},0,-n_{z})}{-A}{0}{(0,-2 P_{1},0)}{(0,0,0)}
}
\MOOJointClass{12}{e}{\(G_{e}=\bigl\{\)\(\{E\mathbin{\Vert} E\}\),\allowbreak{} \(\{\Theta\mathbin{\Vert} E\}\),\allowbreak{} \(\{C_{2\perp}\Theta\mathbin{\Vert} \sigma_{z}\}\),\allowbreak{} \(\{C_{2\perp}\mathbin{\Vert} \sigma_{z}\}\)\(\bigr\}\)}{
  \MOOJointRow{\{E\mathbin{\Vert} E\}}{(n_{x},n_{y},0)}{0}{0}{(P_{2},P_{1},0)}{(0,0,0)}
  \MOOJointRow{\{E\mathbin{\Vert} C_{3}^{+}\}}{(\frac{-n_{x}-\sqrt{3} n_{y}}{2},\frac{\sqrt{3} n_{x}-n_{y}}{2},0)}{0}{0}{(\frac{-\sqrt{3} P_{1}-P_{2}}{2},\frac{-P_{1}+\sqrt{3} P_{2}}{2},0)}{(0,0,0)}
  \MOOJointRow{\{E\mathbin{\Vert} C_{3}^{-}\}}{(\frac{-n_{x}+\sqrt{3} n_{y}}{2},\frac{-\sqrt{3} n_{x}-n_{y}}{2},0)}{0}{0}{(\frac{\sqrt{3} P_{1}-P_{2}}{2},\frac{-P_{1}-\sqrt{3} P_{2}}{2},0)}{(0,0,0)}
  \MOOJointRow{\{E\mathbin{\Vert} \sigma_{z}\}}{(-n_{x},-n_{y},0)}{0}{0}{(P_{2},P_{1},0)}{(0,0,0)}
  \MOOJointRow{\{E\mathbin{\Vert} S_{3}^{+}\}}{(\frac{n_{x}+\sqrt{3} n_{y}}{2},\frac{-\sqrt{3} n_{x}+n_{y}}{2},0)}{0}{0}{(\frac{-\sqrt{3} P_{1}-P_{2}}{2},\frac{-P_{1}+\sqrt{3} P_{2}}{2},0)}{(0,0,0)}
  \MOOJointRow{\{E\mathbin{\Vert} S_{3}^{-}\}}{(\frac{n_{x}-\sqrt{3} n_{y}}{2},\frac{\sqrt{3} n_{x}+n_{y}}{2},0)}{0}{0}{(\frac{\sqrt{3} P_{1}-P_{2}}{2},\frac{-P_{1}-\sqrt{3} P_{2}}{2},0)}{(0,0,0)}
  \MOOJointRow{\{E\mathbin{\Vert} C_{23}^{''}\}}{(\frac{n_{x}-\sqrt{3} n_{y}}{2},\frac{-\sqrt{3} n_{x}-n_{y}}{2},0)}{0}{0}{(\frac{-\sqrt{3} P_{1}+P_{2}}{2},\frac{-P_{1}-\sqrt{3} P_{2}}{2},0)}{(0,0,0)}
  \MOOJointRow{\{E\mathbin{\Vert} C_{2y}\}}{(-n_{x},n_{y},0)}{0}{0}{(-P_{2},P_{1},0)}{(0,0,0)}
  \MOOJointRow{\{E\mathbin{\Vert} C_{22}^{''}\}}{(\frac{n_{x}+\sqrt{3} n_{y}}{2},\frac{\sqrt{3} n_{x}-n_{y}}{2},0)}{0}{0}{(\frac{\sqrt{3} P_{1}+P_{2}}{2},\frac{-P_{1}+\sqrt{3} P_{2}}{2},0)}{(0,0,0)}
  \MOOJointRow{\{E\mathbin{\Vert} \sigma_{d3}\}}{(\frac{-n_{x}+\sqrt{3} n_{y}}{2},\frac{\sqrt{3} n_{x}+n_{y}}{2},0)}{0}{0}{(\frac{-\sqrt{3} P_{1}+P_{2}}{2},\frac{-P_{1}-\sqrt{3} P_{2}}{2},0)}{(0,0,0)}
  \MOOJointRow{\{E\mathbin{\Vert} \sigma_{x}\}}{(n_{x},-n_{y},0)}{0}{0}{(-P_{2},P_{1},0)}{(0,0,0)}
  \MOOJointRow{\{E\mathbin{\Vert} \sigma_{d2}\}}{(\frac{-n_{x}-\sqrt{3} n_{y}}{2},\frac{-\sqrt{3} n_{x}+n_{y}}{2},0)}{0}{0}{(\frac{\sqrt{3} P_{1}+P_{2}}{2},\frac{-P_{1}+\sqrt{3} P_{2}}{2},0)}{(0,0,0)}
}
\MOOJointClass{12}{f}{\(G_{f}=\bigl\{\)\(\{E\mathbin{\Vert} E\}\),\allowbreak{} \(\{\Theta\mathbin{\Vert} E\}\),\allowbreak{} \(\{C_{2\perp}\Theta\mathbin{\Vert} \sigma_{d3}\}\),\allowbreak{} \(\{C_{2\perp}\mathbin{\Vert} \sigma_{d3}\}\)\(\bigr\}\)}{
  \MOOJointRow{\{E\mathbin{\Vert} E\}}{(\sqrt{3} n_{x},-n_{x},n_{z})}{0}{0}{(-\sqrt{3} P_{2},P_{2},P_{1})}{(0,0,0)}
  \MOOJointRow{\{E\mathbin{\Vert} C_{3}^{+}\}}{(0,2 n_{x},n_{z})}{0}{0}{(0,-2 P_{2},P_{1})}{(0,0,0)}
  \MOOJointRow{\{E\mathbin{\Vert} C_{3}^{-}\}}{(-\sqrt{3} n_{x},-n_{x},n_{z})}{0}{0}{(\sqrt{3} P_{2},P_{2},P_{1})}{(0,0,0)}
  \MOOJointRow{\{E\mathbin{\Vert} \sigma_{z}\}}{(-\sqrt{3} n_{x},n_{x},n_{z})}{0}{0}{(-\sqrt{3} P_{2},P_{2},-P_{1})}{(0,0,0)}
  \MOOJointRow{\{E\mathbin{\Vert} S_{3}^{+}\}}{(0,-2 n_{x},n_{z})}{0}{0}{(0,-2 P_{2},-P_{1})}{(0,0,0)}
  \MOOJointRow{\{E\mathbin{\Vert} S_{3}^{-}\}}{(\sqrt{3} n_{x},n_{x},n_{z})}{0}{0}{(\sqrt{3} P_{2},P_{2},-P_{1})}{(0,0,0)}
  \MOOJointRow{\{E\mathbin{\Vert} C_{23}^{''}\}}{(\sqrt{3} n_{x},-n_{x},-n_{z})}{0}{0}{(-\sqrt{3} P_{2},P_{2},-P_{1})}{(0,0,0)}
  \MOOJointRow{\{E\mathbin{\Vert} C_{2y}\}}{(-\sqrt{3} n_{x},-n_{x},-n_{z})}{0}{0}{(\sqrt{3} P_{2},P_{2},-P_{1})}{(0,0,0)}
  \MOOJointRow{\{E\mathbin{\Vert} C_{22}^{''}\}}{(0,2 n_{x},-n_{z})}{0}{0}{(0,-2 P_{2},-P_{1})}{(0,0,0)}
  \MOOJointRow{\{E\mathbin{\Vert} \sigma_{d3}\}}{(-\sqrt{3} n_{x},n_{x},-n_{z})}{0}{0}{(-\sqrt{3} P_{2},P_{2},P_{1})}{(0,0,0)}
  \MOOJointRow{\{E\mathbin{\Vert} \sigma_{x}\}}{(\sqrt{3} n_{x},n_{x},-n_{z})}{0}{0}{(\sqrt{3} P_{2},P_{2},P_{1})}{(0,0,0)}
  \MOOJointRow{\{E\mathbin{\Vert} \sigma_{d2}\}}{(0,-2 n_{x},-n_{z})}{0}{0}{(0,-2 P_{2},P_{1})}{(0,0,0)}
}
\MOOJointClass{24}{g}{\(G_{g}=\bigl\{\)\(\{E\mathbin{\Vert} E\}\),\allowbreak{} \(\{\Theta\mathbin{\Vert} E\}\)\(\bigr\}\)}{
  \MOOJointRow{\{E\mathbin{\Vert} E\}}{(n_{x},n_{y},n_{z})}{A}{0}{(P_{3},P_{2},P_{1})}{(0,0,0)}
  \MOOJointRow{\{E\mathbin{\Vert} C_{3}^{+}\}}{(\frac{-n_{x}-\sqrt{3} n_{y}}{2},\frac{\sqrt{3} n_{x}-n_{y}}{2},n_{z})}{A}{0}{(\frac{-\sqrt{3} P_{2}-P_{3}}{2},\frac{-P_{2}+\sqrt{3} P_{3}}{2},P_{1})}{(0,0,0)}
  \MOOJointRow{\{E\mathbin{\Vert} C_{3}^{-}\}}{(\frac{-n_{x}+\sqrt{3} n_{y}}{2},\frac{-\sqrt{3} n_{x}-n_{y}}{2},n_{z})}{A}{0}{(\frac{\sqrt{3} P_{2}-P_{3}}{2},\frac{-P_{2}-\sqrt{3} P_{3}}{2},P_{1})}{(0,0,0)}
  \MOOJointRow{\{E\mathbin{\Vert} \sigma_{z}\}}{(-n_{x},-n_{y},n_{z})}{-A}{0}{(P_{3},P_{2},-P_{1})}{(0,0,0)}
  \MOOJointRow{\{E\mathbin{\Vert} S_{3}^{+}\}}{(\frac{n_{x}+\sqrt{3} n_{y}}{2},\frac{-\sqrt{3} n_{x}+n_{y}}{2},n_{z})}{-A}{0}{(\frac{-\sqrt{3} P_{2}-P_{3}}{2},\frac{-P_{2}+\sqrt{3} P_{3}}{2},-P_{1})}{(0,0,0)}
  \MOOJointRow{\{E\mathbin{\Vert} S_{3}^{-}\}}{(\frac{n_{x}-\sqrt{3} n_{y}}{2},\frac{\sqrt{3} n_{x}+n_{y}}{2},n_{z})}{-A}{0}{(\frac{\sqrt{3} P_{2}-P_{3}}{2},\frac{-P_{2}-\sqrt{3} P_{3}}{2},-P_{1})}{(0,0,0)}
  \MOOJointRow{\{E\mathbin{\Vert} C_{23}^{''}\}}{(\frac{n_{x}-\sqrt{3} n_{y}}{2},\frac{-\sqrt{3} n_{x}-n_{y}}{2},-n_{z})}{A}{0}{(\frac{-\sqrt{3} P_{2}+P_{3}}{2},\frac{-P_{2}-\sqrt{3} P_{3}}{2},-P_{1})}{(0,0,0)}
  \MOOJointRow{\{E\mathbin{\Vert} C_{2y}\}}{(-n_{x},n_{y},-n_{z})}{A}{0}{(-P_{3},P_{2},-P_{1})}{(0,0,0)}
  \MOOJointRow{\{E\mathbin{\Vert} C_{22}^{''}\}}{(\frac{n_{x}+\sqrt{3} n_{y}}{2},\frac{\sqrt{3} n_{x}-n_{y}}{2},-n_{z})}{A}{0}{(\frac{\sqrt{3} P_{2}+P_{3}}{2},\frac{-P_{2}+\sqrt{3} P_{3}}{2},-P_{1})}{(0,0,0)}
  \MOOJointRow{\{E\mathbin{\Vert} \sigma_{d3}\}}{(\frac{-n_{x}+\sqrt{3} n_{y}}{2},\frac{\sqrt{3} n_{x}+n_{y}}{2},-n_{z})}{-A}{0}{(\frac{-\sqrt{3} P_{2}+P_{3}}{2},\frac{-P_{2}-\sqrt{3} P_{3}}{2},P_{1})}{(0,0,0)}
  \MOOJointRow{\{E\mathbin{\Vert} \sigma_{x}\}}{(n_{x},-n_{y},-n_{z})}{-A}{0}{(-P_{3},P_{2},P_{1})}{(0,0,0)}
  \MOOJointRow{\{E\mathbin{\Vert} \sigma_{d2}\}}{(\frac{-n_{x}-\sqrt{3} n_{y}}{2},\frac{-\sqrt{3} n_{x}+n_{y}}{2},-n_{z})}{-A}{0}{(\frac{\sqrt{3} P_{2}+P_{3}}{2},\frac{-P_{2}+\sqrt{3} P_{3}}{2},P_{1})}{(0,0,0)}
  \MOOJointRow{\{C_{2\perp}\Theta\mathbin{\Vert} E\}}{(-n_{x},-n_{y},-n_{z})}{A}{0}{(P_{3},P_{2},P_{1})}{(0,0,0)}
  \MOOJointRow{\{C_{2\perp}\Theta\mathbin{\Vert} C_{3}^{+}\}}{(\frac{n_{x}+\sqrt{3} n_{y}}{2},\frac{-\sqrt{3} n_{x}+n_{y}}{2},-n_{z})}{A}{0}{(\frac{-\sqrt{3} P_{2}-P_{3}}{2},\frac{-P_{2}+\sqrt{3} P_{3}}{2},P_{1})}{(0,0,0)}
  \MOOJointRow{\{C_{2\perp}\Theta\mathbin{\Vert} C_{3}^{-}\}}{(\frac{n_{x}-\sqrt{3} n_{y}}{2},\frac{\sqrt{3} n_{x}+n_{y}}{2},-n_{z})}{A}{0}{(\frac{\sqrt{3} P_{2}-P_{3}}{2},\frac{-P_{2}-\sqrt{3} P_{3}}{2},P_{1})}{(0,0,0)}
  \MOOJointRow{\{C_{2\perp}\Theta\mathbin{\Vert} \sigma_{z}\}}{(n_{x},n_{y},-n_{z})}{-A}{0}{(P_{3},P_{2},-P_{1})}{(0,0,0)}
  \MOOJointRow{\{C_{2\perp}\Theta\mathbin{\Vert} S_{3}^{+}\}}{(\frac{-n_{x}-\sqrt{3} n_{y}}{2},\frac{\sqrt{3} n_{x}-n_{y}}{2},-n_{z})}{-A}{0}{(\frac{-\sqrt{3} P_{2}-P_{3}}{2},\frac{-P_{2}+\sqrt{3} P_{3}}{2},-P_{1})}{(0,0,0)}
  \MOOJointRow{\{C_{2\perp}\Theta\mathbin{\Vert} S_{3}^{-}\}}{(\frac{-n_{x}+\sqrt{3} n_{y}}{2},\frac{-\sqrt{3} n_{x}-n_{y}}{2},-n_{z})}{-A}{0}{(\frac{\sqrt{3} P_{2}-P_{3}}{2},\frac{-P_{2}-\sqrt{3} P_{3}}{2},-P_{1})}{(0,0,0)}
  \MOOJointRow{\{C_{2\perp}\Theta\mathbin{\Vert} C_{23}^{''}\}}{(\frac{-n_{x}+\sqrt{3} n_{y}}{2},\frac{\sqrt{3} n_{x}+n_{y}}{2},n_{z})}{A}{0}{(\frac{-\sqrt{3} P_{2}+P_{3}}{2},\frac{-P_{2}-\sqrt{3} P_{3}}{2},-P_{1})}{(0,0,0)}
  \MOOJointRow{\{C_{2\perp}\Theta\mathbin{\Vert} C_{2y}\}}{(n_{x},-n_{y},n_{z})}{A}{0}{(-P_{3},P_{2},-P_{1})}{(0,0,0)}
  \MOOJointRow{\{C_{2\perp}\Theta\mathbin{\Vert} C_{22}^{''}\}}{(\frac{-n_{x}-\sqrt{3} n_{y}}{2},\frac{-\sqrt{3} n_{x}+n_{y}}{2},n_{z})}{A}{0}{(\frac{\sqrt{3} P_{2}+P_{3}}{2},\frac{-P_{2}+\sqrt{3} P_{3}}{2},-P_{1})}{(0,0,0)}
  \MOOJointRow{\{C_{2\perp}\Theta\mathbin{\Vert} \sigma_{d3}\}}{(\frac{n_{x}-\sqrt{3} n_{y}}{2},\frac{-\sqrt{3} n_{x}-n_{y}}{2},n_{z})}{-A}{0}{(\frac{-\sqrt{3} P_{2}+P_{3}}{2},\frac{-P_{2}-\sqrt{3} P_{3}}{2},P_{1})}{(0,0,0)}
  \MOOJointRow{\{C_{2\perp}\Theta\mathbin{\Vert} \sigma_{x}\}}{(-n_{x},n_{y},n_{z})}{-A}{0}{(-P_{3},P_{2},P_{1})}{(0,0,0)}
  \MOOJointRow{\{C_{2\perp}\Theta\mathbin{\Vert} \sigma_{d2}\}}{(\frac{n_{x}+\sqrt{3} n_{y}}{2},\frac{\sqrt{3} n_{x}-n_{y}}{2},n_{z})}{-A}{0}{(\frac{\sqrt{3} P_{2}+P_{3}}{2},\frac{-P_{2}+\sqrt{3} P_{3}}{2},P_{1})}{(0,0,0)}
}
\MOOJointEndTable

\MOOJointTable{Wyckoff MOOs and tensorial forms for \mbox{\texttt{191.1.1.1.L}}, \mbox{\texttt{192.1.1.1.L}}, \mbox{\texttt{193.1.1.1.L}}, \mbox{\texttt{194.1.1.1.L}}}{tab:magnetic-orientation-150,tab:moo-responses-150}
\MOOJointClass{2}{a}{\(G_{a}=\bigl\{\)\(\{E\mathbin{\Vert} E\}\),\allowbreak{} \(\{E\mathbin{\Vert} C_{3}^{+}\}\),\allowbreak{} \(\{E\mathbin{\Vert} C_{3}^{-}\}\),\allowbreak{} \(\{E\mathbin{\Vert} C_{2z}\}\),\allowbreak{} \(\{E\mathbin{\Vert} C_{6}^{-}\}\),\allowbreak{} \(\{E\mathbin{\Vert} C_{6}^{+}\}\),\allowbreak{} \(\{E\mathbin{\Vert} I\}\),\allowbreak{} \(\{E\mathbin{\Vert} S_{6}^{-}\}\),\allowbreak{} \(\{E\mathbin{\Vert} S_{6}^{+}\}\),\allowbreak{} \(\{E\mathbin{\Vert} \sigma_{z}\}\),\allowbreak{} \(\{E\mathbin{\Vert} S_{3}^{+}\}\),\allowbreak{} \(\{E\mathbin{\Vert} S_{3}^{-}\}\),\allowbreak{} \(\{C_{2\perp}\Theta\mathbin{\Vert} C_{23}^{''}\}\),\allowbreak{} \(\{C_{2\perp}\Theta\mathbin{\Vert} C_{2y}\}\),\allowbreak{} \(\{C_{2\perp}\Theta\mathbin{\Vert} C_{22}^{''}\}\),\allowbreak{} \(\{C_{2\perp}\Theta\mathbin{\Vert} C_{23}^{'}\}\),\allowbreak{} \(\{C_{2\perp}\Theta\mathbin{\Vert} C_{2x}\}\),\allowbreak{} \(\{C_{2\perp}\Theta\mathbin{\Vert} C_{22}^{'}\}\),\allowbreak{} \(\{C_{2\perp}\Theta\mathbin{\Vert} \sigma_{v3}\}\),\allowbreak{} \(\{C_{2\perp}\Theta\mathbin{\Vert} \sigma_{y}\}\),\allowbreak{} \(\{C_{2\perp}\Theta\mathbin{\Vert} \sigma_{v2}\}\),\allowbreak{} \(\{C_{2\perp}\Theta\mathbin{\Vert} \sigma_{d3}\}\),\allowbreak{} \(\{C_{2\perp}\Theta\mathbin{\Vert} \sigma_{x}\}\),\allowbreak{} \(\{C_{2\perp}\Theta\mathbin{\Vert} \sigma_{d2}\}\)\(\bigr\}\)}{
  \MOOJointRow{\{E\mathbin{\Vert} E\}}{(0,0,1)}{0}{0}{(0,0,0)}{(0,0,M_{1})}
  \MOOJointRow{\{E\mathbin{\Vert} C_{23}^{''}\}}{(0,0,-1)}{0}{0}{(0,0,0)}{(0,0,-M_{1})}
}
\MOOJointClass{6}{b}{\(G_{b}=\bigl\{\)\(\{E\mathbin{\Vert} E\}\),\allowbreak{} \(\{E\mathbin{\Vert} C_{23}^{''}\}\),\allowbreak{} \(\{E\mathbin{\Vert} I\}\),\allowbreak{} \(\{E\mathbin{\Vert} \sigma_{v3}\}\),\allowbreak{} \(\{C_{2\perp}\Theta\mathbin{\Vert} C_{2z}\}\),\allowbreak{} \(\{C_{2\perp}\Theta\mathbin{\Vert} C_{23}^{'}\}\),\allowbreak{} \(\{C_{2\perp}\Theta\mathbin{\Vert} \sigma_{z}\}\),\allowbreak{} \(\{C_{2\perp}\Theta\mathbin{\Vert} \sigma_{d3}\}\)\(\bigr\}\)}{
  \MOOJointRow{\{E\mathbin{\Vert} E\}}{(\sqrt{3},-1,0)}{0}{0}{(0,0,0)}{(-\sqrt{3} M_{1},M_{1},0)}
  \MOOJointRow{\{E\mathbin{\Vert} C_{3}^{+}\}}{(0,2,0)}{0}{0}{(0,0,0)}{(0,-2 M_{1},0)}
  \MOOJointRow{\{E\mathbin{\Vert} C_{3}^{-}\}}{(-\sqrt{3},-1,0)}{0}{0}{(0,0,0)}{(\sqrt{3} M_{1},M_{1},0)}
  \MOOJointRow{\{E\mathbin{\Vert} C_{2z}\}}{(-\sqrt{3},1,0)}{0}{0}{(0,0,0)}{(\sqrt{3} M_{1},-M_{1},0)}
  \MOOJointRow{\{E\mathbin{\Vert} C_{6}^{-}\}}{(0,-2,0)}{0}{0}{(0,0,0)}{(0,2 M_{1},0)}
  \MOOJointRow{\{E\mathbin{\Vert} C_{6}^{+}\}}{(\sqrt{3},1,0)}{0}{0}{(0,0,0)}{(-\sqrt{3} M_{1},-M_{1},0)}
}
\MOOJointClass{6}{c}{\(G_{c}=\bigl\{\)\(\{E\mathbin{\Vert} E\}\),\allowbreak{} \(\{E\mathbin{\Vert} C_{23}^{'}\}\),\allowbreak{} \(\{E\mathbin{\Vert} I\}\),\allowbreak{} \(\{E\mathbin{\Vert} \sigma_{d3}\}\),\allowbreak{} \(\{C_{2\perp}\Theta\mathbin{\Vert} C_{2z}\}\),\allowbreak{} \(\{C_{2\perp}\Theta\mathbin{\Vert} C_{23}^{''}\}\),\allowbreak{} \(\{C_{2\perp}\Theta\mathbin{\Vert} \sigma_{z}\}\),\allowbreak{} \(\{C_{2\perp}\Theta\mathbin{\Vert} \sigma_{v3}\}\)\(\bigr\}\)}{
  \MOOJointRow{\{E\mathbin{\Vert} E\}}{(1,\sqrt{3},0)}{0}{0}{(0,0,0)}{(\frac{M_{1}}{\sqrt{3}},M_{1},0)}
  \MOOJointRow{\{E\mathbin{\Vert} C_{3}^{+}\}}{(-2,0,0)}{0}{0}{(0,0,0)}{(\frac{-2 M_{1}}{\sqrt{3}},0,0)}
  \MOOJointRow{\{E\mathbin{\Vert} C_{3}^{-}\}}{(1,-\sqrt{3},0)}{0}{0}{(0,0,0)}{(\frac{M_{1}}{\sqrt{3}},-M_{1},0)}
  \MOOJointRow{\{E\mathbin{\Vert} C_{2z}\}}{(-1,-\sqrt{3},0)}{0}{0}{(0,0,0)}{(-\frac{M_{1}}{\sqrt{3}},-M_{1},0)}
  \MOOJointRow{\{E\mathbin{\Vert} C_{6}^{-}\}}{(2,0,0)}{0}{0}{(0,0,0)}{(\frac{2 M_{1}}{\sqrt{3}},0,0)}
  \MOOJointRow{\{E\mathbin{\Vert} C_{6}^{+}\}}{(-1,\sqrt{3},0)}{0}{0}{(0,0,0)}{(-\frac{M_{1}}{\sqrt{3}},M_{1},0)}
}
\MOOJointClass{12}{d}{\(G_{d}=\bigl\{\)\(\{E\mathbin{\Vert} E\}\),\allowbreak{} \(\{E\mathbin{\Vert} I\}\),\allowbreak{} \(\{C_{2\perp}\Theta\mathbin{\Vert} C_{2z}\}\),\allowbreak{} \(\{C_{2\perp}\Theta\mathbin{\Vert} \sigma_{z}\}\)\(\bigr\}\)}{
  \MOOJointRow{\{E\mathbin{\Vert} E\}}{(n_{x},n_{y},0)}{0}{0}{(0,0,0)}{(M_{2},M_{1},0)}
  \MOOJointRow{\{E\mathbin{\Vert} C_{3}^{+}\}}{(\frac{-n_{x}-\sqrt{3} n_{y}}{2},\frac{\sqrt{3} n_{x}-n_{y}}{2},0)}{0}{0}{(0,0,0)}{(\frac{-\sqrt{3} M_{1}-M_{2}}{2},\frac{-M_{1}+\sqrt{3} M_{2}}{2},0)}
  \MOOJointRow{\{E\mathbin{\Vert} C_{3}^{-}\}}{(\frac{-n_{x}+\sqrt{3} n_{y}}{2},\frac{-\sqrt{3} n_{x}-n_{y}}{2},0)}{0}{0}{(0,0,0)}{(\frac{\sqrt{3} M_{1}-M_{2}}{2},\frac{-M_{1}-\sqrt{3} M_{2}}{2},0)}
  \MOOJointRow{\{E\mathbin{\Vert} C_{2z}\}}{(-n_{x},-n_{y},0)}{0}{0}{(0,0,0)}{(-M_{2},-M_{1},0)}
  \MOOJointRow{\{E\mathbin{\Vert} C_{6}^{-}\}}{(\frac{n_{x}+\sqrt{3} n_{y}}{2},\frac{-\sqrt{3} n_{x}+n_{y}}{2},0)}{0}{0}{(0,0,0)}{(\frac{\sqrt{3} M_{1}+M_{2}}{2},\frac{M_{1}-\sqrt{3} M_{2}}{2},0)}
  \MOOJointRow{\{E\mathbin{\Vert} C_{6}^{+}\}}{(\frac{n_{x}-\sqrt{3} n_{y}}{2},\frac{\sqrt{3} n_{x}+n_{y}}{2},0)}{0}{0}{(0,0,0)}{(\frac{-\sqrt{3} M_{1}+M_{2}}{2},\frac{M_{1}+\sqrt{3} M_{2}}{2},0)}
  \MOOJointRow{\{E\mathbin{\Vert} C_{23}^{''}\}}{(\frac{n_{x}-\sqrt{3} n_{y}}{2},\frac{-\sqrt{3} n_{x}-n_{y}}{2},0)}{0}{0}{(0,0,0)}{(\frac{-\sqrt{3} M_{1}+M_{2}}{2},\frac{-M_{1}-\sqrt{3} M_{2}}{2},0)}
  \MOOJointRow{\{E\mathbin{\Vert} C_{2y}\}}{(-n_{x},n_{y},0)}{0}{0}{(0,0,0)}{(-M_{2},M_{1},0)}
  \MOOJointRow{\{E\mathbin{\Vert} C_{22}^{''}\}}{(\frac{n_{x}+\sqrt{3} n_{y}}{2},\frac{\sqrt{3} n_{x}-n_{y}}{2},0)}{0}{0}{(0,0,0)}{(\frac{\sqrt{3} M_{1}+M_{2}}{2},\frac{-M_{1}+\sqrt{3} M_{2}}{2},0)}
  \MOOJointRow{\{E\mathbin{\Vert} C_{23}^{'}\}}{(\frac{-n_{x}+\sqrt{3} n_{y}}{2},\frac{\sqrt{3} n_{x}+n_{y}}{2},0)}{0}{0}{(0,0,0)}{(\frac{\sqrt{3} M_{1}-M_{2}}{2},\frac{M_{1}+\sqrt{3} M_{2}}{2},0)}
  \MOOJointRow{\{E\mathbin{\Vert} C_{2x}\}}{(n_{x},-n_{y},0)}{0}{0}{(0,0,0)}{(M_{2},-M_{1},0)}
  \MOOJointRow{\{E\mathbin{\Vert} C_{22}^{'}\}}{(\frac{-n_{x}-\sqrt{3} n_{y}}{2},\frac{-\sqrt{3} n_{x}+n_{y}}{2},0)}{0}{0}{(0,0,0)}{(\frac{-\sqrt{3} M_{1}-M_{2}}{2},\frac{M_{1}-\sqrt{3} M_{2}}{2},0)}
}
\MOOJointClass{12}{e}{\(G_{e}=\bigl\{\)\(\{E\mathbin{\Vert} E\}\),\allowbreak{} \(\{E\mathbin{\Vert} I\}\),\allowbreak{} \(\{C_{2\perp}\Theta\mathbin{\Vert} C_{23}^{''}\}\),\allowbreak{} \(\{C_{2\perp}\Theta\mathbin{\Vert} \sigma_{v3}\}\)\(\bigr\}\)}{
  \MOOJointRow{\{E\mathbin{\Vert} E\}}{(n_{x},\sqrt{3} n_{x},n_{z})}{0}{0}{(0,0,0)}{(\frac{M_{2}}{\sqrt{3}},M_{2},M_{1})}
  \MOOJointRow{\{E\mathbin{\Vert} C_{3}^{+}\}}{(-2 n_{x},0,n_{z})}{0}{0}{(0,0,0)}{(\frac{-2 M_{2}}{\sqrt{3}},0,M_{1})}
  \MOOJointRow{\{E\mathbin{\Vert} C_{3}^{-}\}}{(n_{x},-\sqrt{3} n_{x},n_{z})}{0}{0}{(0,0,0)}{(\frac{M_{2}}{\sqrt{3}},-M_{2},M_{1})}
  \MOOJointRow{\{E\mathbin{\Vert} C_{2z}\}}{(-n_{x},-\sqrt{3} n_{x},n_{z})}{0}{0}{(0,0,0)}{(-\frac{M_{2}}{\sqrt{3}},-M_{2},M_{1})}
  \MOOJointRow{\{E\mathbin{\Vert} C_{6}^{-}\}}{(2 n_{x},0,n_{z})}{0}{0}{(0,0,0)}{(\frac{2 M_{2}}{\sqrt{3}},0,M_{1})}
  \MOOJointRow{\{E\mathbin{\Vert} C_{6}^{+}\}}{(-n_{x},\sqrt{3} n_{x},n_{z})}{0}{0}{(0,0,0)}{(-\frac{M_{2}}{\sqrt{3}},M_{2},M_{1})}
  \MOOJointRow{\{E\mathbin{\Vert} C_{23}^{''}\}}{(-n_{x},-\sqrt{3} n_{x},-n_{z})}{0}{0}{(0,0,0)}{(-\frac{M_{2}}{\sqrt{3}},-M_{2},-M_{1})}
  \MOOJointRow{\{E\mathbin{\Vert} C_{2y}\}}{(-n_{x},\sqrt{3} n_{x},-n_{z})}{0}{0}{(0,0,0)}{(-\frac{M_{2}}{\sqrt{3}},M_{2},-M_{1})}
  \MOOJointRow{\{E\mathbin{\Vert} C_{22}^{''}\}}{(2 n_{x},0,-n_{z})}{0}{0}{(0,0,0)}{(\frac{2 M_{2}}{\sqrt{3}},0,-M_{1})}
  \MOOJointRow{\{E\mathbin{\Vert} C_{23}^{'}\}}{(n_{x},\sqrt{3} n_{x},-n_{z})}{0}{0}{(0,0,0)}{(\frac{M_{2}}{\sqrt{3}},M_{2},-M_{1})}
  \MOOJointRow{\{E\mathbin{\Vert} C_{2x}\}}{(n_{x},-\sqrt{3} n_{x},-n_{z})}{0}{0}{(0,0,0)}{(\frac{M_{2}}{\sqrt{3}},-M_{2},-M_{1})}
  \MOOJointRow{\{E\mathbin{\Vert} C_{22}^{'}\}}{(-2 n_{x},0,-n_{z})}{0}{0}{(0,0,0)}{(\frac{-2 M_{2}}{\sqrt{3}},0,-M_{1})}
}
\MOOJointClass{12}{f}{\(G_{f}=\bigl\{\)\(\{E\mathbin{\Vert} E\}\),\allowbreak{} \(\{E\mathbin{\Vert} I\}\),\allowbreak{} \(\{C_{2\perp}\Theta\mathbin{\Vert} C_{23}^{'}\}\),\allowbreak{} \(\{C_{2\perp}\Theta\mathbin{\Vert} \sigma_{d3}\}\)\(\bigr\}\)}{
  \MOOJointRow{\{E\mathbin{\Vert} E\}}{(\sqrt{3} n_{x},-n_{x},n_{z})}{0}{0}{(0,0,0)}{(-\sqrt{3} M_{2},M_{2},M_{1})}
  \MOOJointRow{\{E\mathbin{\Vert} C_{3}^{+}\}}{(0,2 n_{x},n_{z})}{0}{0}{(0,0,0)}{(0,-2 M_{2},M_{1})}
  \MOOJointRow{\{E\mathbin{\Vert} C_{3}^{-}\}}{(-\sqrt{3} n_{x},-n_{x},n_{z})}{0}{0}{(0,0,0)}{(\sqrt{3} M_{2},M_{2},M_{1})}
  \MOOJointRow{\{E\mathbin{\Vert} C_{2z}\}}{(-\sqrt{3} n_{x},n_{x},n_{z})}{0}{0}{(0,0,0)}{(\sqrt{3} M_{2},-M_{2},M_{1})}
  \MOOJointRow{\{E\mathbin{\Vert} C_{6}^{-}\}}{(0,-2 n_{x},n_{z})}{0}{0}{(0,0,0)}{(0,2 M_{2},M_{1})}
  \MOOJointRow{\{E\mathbin{\Vert} C_{6}^{+}\}}{(\sqrt{3} n_{x},n_{x},n_{z})}{0}{0}{(0,0,0)}{(-\sqrt{3} M_{2},-M_{2},M_{1})}
  \MOOJointRow{\{E\mathbin{\Vert} C_{23}^{''}\}}{(\sqrt{3} n_{x},-n_{x},-n_{z})}{0}{0}{(0,0,0)}{(-\sqrt{3} M_{2},M_{2},-M_{1})}
  \MOOJointRow{\{E\mathbin{\Vert} C_{2y}\}}{(-\sqrt{3} n_{x},-n_{x},-n_{z})}{0}{0}{(0,0,0)}{(\sqrt{3} M_{2},M_{2},-M_{1})}
  \MOOJointRow{\{E\mathbin{\Vert} C_{22}^{''}\}}{(0,2 n_{x},-n_{z})}{0}{0}{(0,0,0)}{(0,-2 M_{2},-M_{1})}
  \MOOJointRow{\{E\mathbin{\Vert} C_{23}^{'}\}}{(-\sqrt{3} n_{x},n_{x},-n_{z})}{0}{0}{(0,0,0)}{(\sqrt{3} M_{2},-M_{2},-M_{1})}
  \MOOJointRow{\{E\mathbin{\Vert} C_{2x}\}}{(\sqrt{3} n_{x},n_{x},-n_{z})}{0}{0}{(0,0,0)}{(-\sqrt{3} M_{2},-M_{2},-M_{1})}
  \MOOJointRow{\{E\mathbin{\Vert} C_{22}^{'}\}}{(0,-2 n_{x},-n_{z})}{0}{0}{(0,0,0)}{(0,2 M_{2},-M_{1})}
}
\MOOJointClass{24}{g}{\(G_{g}=\bigl\{\)\(\{E\mathbin{\Vert} E\}\),\allowbreak{} \(\{E\mathbin{\Vert} I\}\)\(\bigr\}\)}{
  \MOOJointRow{\{E\mathbin{\Vert} E\}}{(n_{x},n_{y},n_{z})}{0}{0}{(0,0,0)}{(M_{3},M_{2},M_{1})}
  \MOOJointRow{\{E\mathbin{\Vert} C_{3}^{+}\}}{(\frac{-n_{x}-\sqrt{3} n_{y}}{2},\frac{\sqrt{3} n_{x}-n_{y}}{2},n_{z})}{0}{0}{(0,0,0)}{(\frac{-\sqrt{3} M_{2}-M_{3}}{2},\frac{-M_{2}+\sqrt{3} M_{3}}{2},M_{1})}
  \MOOJointRow{\{E\mathbin{\Vert} C_{3}^{-}\}}{(\frac{-n_{x}+\sqrt{3} n_{y}}{2},\frac{-\sqrt{3} n_{x}-n_{y}}{2},n_{z})}{0}{0}{(0,0,0)}{(\frac{\sqrt{3} M_{2}-M_{3}}{2},\frac{-M_{2}-\sqrt{3} M_{3}}{2},M_{1})}
  \MOOJointRow{\{E\mathbin{\Vert} C_{2z}\}}{(-n_{x},-n_{y},n_{z})}{0}{0}{(0,0,0)}{(-M_{3},-M_{2},M_{1})}
  \MOOJointRow{\{E\mathbin{\Vert} C_{6}^{-}\}}{(\frac{n_{x}+\sqrt{3} n_{y}}{2},\frac{-\sqrt{3} n_{x}+n_{y}}{2},n_{z})}{0}{0}{(0,0,0)}{(\frac{\sqrt{3} M_{2}+M_{3}}{2},\frac{M_{2}-\sqrt{3} M_{3}}{2},M_{1})}
  \MOOJointRow{\{E\mathbin{\Vert} C_{6}^{+}\}}{(\frac{n_{x}-\sqrt{3} n_{y}}{2},\frac{\sqrt{3} n_{x}+n_{y}}{2},n_{z})}{0}{0}{(0,0,0)}{(\frac{-\sqrt{3} M_{2}+M_{3}}{2},\frac{M_{2}+\sqrt{3} M_{3}}{2},M_{1})}
  \MOOJointRow{\{E\mathbin{\Vert} C_{23}^{''}\}}{(\frac{n_{x}-\sqrt{3} n_{y}}{2},\frac{-\sqrt{3} n_{x}-n_{y}}{2},-n_{z})}{0}{0}{(0,0,0)}{(\frac{-\sqrt{3} M_{2}+M_{3}}{2},\frac{-M_{2}-\sqrt{3} M_{3}}{2},-M_{1})}
  \MOOJointRow{\{E\mathbin{\Vert} C_{2y}\}}{(-n_{x},n_{y},-n_{z})}{0}{0}{(0,0,0)}{(-M_{3},M_{2},-M_{1})}
  \MOOJointRow{\{E\mathbin{\Vert} C_{22}^{''}\}}{(\frac{n_{x}+\sqrt{3} n_{y}}{2},\frac{\sqrt{3} n_{x}-n_{y}}{2},-n_{z})}{0}{0}{(0,0,0)}{(\frac{\sqrt{3} M_{2}+M_{3}}{2},\frac{-M_{2}+\sqrt{3} M_{3}}{2},-M_{1})}
  \MOOJointRow{\{E\mathbin{\Vert} C_{23}^{'}\}}{(\frac{-n_{x}+\sqrt{3} n_{y}}{2},\frac{\sqrt{3} n_{x}+n_{y}}{2},-n_{z})}{0}{0}{(0,0,0)}{(\frac{\sqrt{3} M_{2}-M_{3}}{2},\frac{M_{2}+\sqrt{3} M_{3}}{2},-M_{1})}
  \MOOJointRow{\{E\mathbin{\Vert} C_{2x}\}}{(n_{x},-n_{y},-n_{z})}{0}{0}{(0,0,0)}{(M_{3},-M_{2},-M_{1})}
  \MOOJointRow{\{E\mathbin{\Vert} C_{22}^{'}\}}{(\frac{-n_{x}-\sqrt{3} n_{y}}{2},\frac{-\sqrt{3} n_{x}+n_{y}}{2},-n_{z})}{0}{0}{(0,0,0)}{(\frac{-\sqrt{3} M_{2}-M_{3}}{2},\frac{M_{2}-\sqrt{3} M_{3}}{2},-M_{1})}
  \MOOJointRow{\{C_{2\perp}\Theta\mathbin{\Vert} E\}}{(-n_{x},-n_{y},-n_{z})}{0}{0}{(0,0,0)}{(-M_{3},-M_{2},-M_{1})}
  \MOOJointRow{\{C_{2\perp}\Theta\mathbin{\Vert} C_{3}^{+}\}}{(\frac{n_{x}+\sqrt{3} n_{y}}{2},\frac{-\sqrt{3} n_{x}+n_{y}}{2},-n_{z})}{0}{0}{(0,0,0)}{(\frac{\sqrt{3} M_{2}+M_{3}}{2},\frac{M_{2}-\sqrt{3} M_{3}}{2},-M_{1})}
  \MOOJointRow{\{C_{2\perp}\Theta\mathbin{\Vert} C_{3}^{-}\}}{(\frac{n_{x}-\sqrt{3} n_{y}}{2},\frac{\sqrt{3} n_{x}+n_{y}}{2},-n_{z})}{0}{0}{(0,0,0)}{(\frac{-\sqrt{3} M_{2}+M_{3}}{2},\frac{M_{2}+\sqrt{3} M_{3}}{2},-M_{1})}
  \MOOJointRow{\{C_{2\perp}\Theta\mathbin{\Vert} C_{2z}\}}{(n_{x},n_{y},-n_{z})}{0}{0}{(0,0,0)}{(M_{3},M_{2},-M_{1})}
  \MOOJointRow{\{C_{2\perp}\Theta\mathbin{\Vert} C_{6}^{-}\}}{(\frac{-n_{x}-\sqrt{3} n_{y}}{2},\frac{\sqrt{3} n_{x}-n_{y}}{2},-n_{z})}{0}{0}{(0,0,0)}{(\frac{-\sqrt{3} M_{2}-M_{3}}{2},\frac{-M_{2}+\sqrt{3} M_{3}}{2},-M_{1})}
  \MOOJointRow{\{C_{2\perp}\Theta\mathbin{\Vert} C_{6}^{+}\}}{(\frac{-n_{x}+\sqrt{3} n_{y}}{2},\frac{-\sqrt{3} n_{x}-n_{y}}{2},-n_{z})}{0}{0}{(0,0,0)}{(\frac{\sqrt{3} M_{2}-M_{3}}{2},\frac{-M_{2}-\sqrt{3} M_{3}}{2},-M_{1})}
  \MOOJointRow{\{C_{2\perp}\Theta\mathbin{\Vert} C_{23}^{''}\}}{(\frac{-n_{x}+\sqrt{3} n_{y}}{2},\frac{\sqrt{3} n_{x}+n_{y}}{2},n_{z})}{0}{0}{(0,0,0)}{(\frac{\sqrt{3} M_{2}-M_{3}}{2},\frac{M_{2}+\sqrt{3} M_{3}}{2},M_{1})}
  \MOOJointRow{\{C_{2\perp}\Theta\mathbin{\Vert} C_{2y}\}}{(n_{x},-n_{y},n_{z})}{0}{0}{(0,0,0)}{(M_{3},-M_{2},M_{1})}
  \MOOJointRow{\{C_{2\perp}\Theta\mathbin{\Vert} C_{22}^{''}\}}{(\frac{-n_{x}-\sqrt{3} n_{y}}{2},\frac{-\sqrt{3} n_{x}+n_{y}}{2},n_{z})}{0}{0}{(0,0,0)}{(\frac{-\sqrt{3} M_{2}-M_{3}}{2},\frac{M_{2}-\sqrt{3} M_{3}}{2},M_{1})}
  \MOOJointRow{\{C_{2\perp}\Theta\mathbin{\Vert} C_{23}^{'}\}}{(\frac{n_{x}-\sqrt{3} n_{y}}{2},\frac{-\sqrt{3} n_{x}-n_{y}}{2},n_{z})}{0}{0}{(0,0,0)}{(\frac{-\sqrt{3} M_{2}+M_{3}}{2},\frac{-M_{2}-\sqrt{3} M_{3}}{2},M_{1})}
  \MOOJointRow{\{C_{2\perp}\Theta\mathbin{\Vert} C_{2x}\}}{(-n_{x},n_{y},n_{z})}{0}{0}{(0,0,0)}{(-M_{3},M_{2},M_{1})}
  \MOOJointRow{\{C_{2\perp}\Theta\mathbin{\Vert} C_{22}^{'}\}}{(\frac{n_{x}+\sqrt{3} n_{y}}{2},\frac{\sqrt{3} n_{x}-n_{y}}{2},n_{z})}{0}{0}{(0,0,0)}{(\frac{\sqrt{3} M_{2}+M_{3}}{2},\frac{-M_{2}+\sqrt{3} M_{3}}{2},M_{1})}
}
\MOOJointEndTable

\MOOJointTable{Wyckoff MOOs and tensorial forms for \mbox{\texttt{191.1.2.1.L}}, \mbox{\texttt{192.1.2.1.L}}, \mbox{\texttt{193.1.2.1.L}}, \mbox{\texttt{194.1.2.1.L}}}{tab:magnetic-orientation-151,tab:moo-responses-151}
\MOOJointClass{2}{a}{\(G_{a}=\bigl\{\)\(\{E\mathbin{\Vert} E\}\),\allowbreak{} \(\{E\mathbin{\Vert} C_{3}^{+}\}\),\allowbreak{} \(\{E\mathbin{\Vert} C_{3}^{-}\}\),\allowbreak{} \(\{E\mathbin{\Vert} \sigma_{z}\}\),\allowbreak{} \(\{E\mathbin{\Vert} S_{3}^{+}\}\),\allowbreak{} \(\{E\mathbin{\Vert} S_{3}^{-}\}\),\allowbreak{} \(\{\Theta\mathbin{\Vert} C_{2z}\}\),\allowbreak{} \(\{\Theta\mathbin{\Vert} C_{6}^{-}\}\),\allowbreak{} \(\{\Theta\mathbin{\Vert} C_{6}^{+}\}\),\allowbreak{} \(\{\Theta\mathbin{\Vert} I\}\),\allowbreak{} \(\{\Theta\mathbin{\Vert} S_{6}^{-}\}\),\allowbreak{} \(\{\Theta\mathbin{\Vert} S_{6}^{+}\}\),\allowbreak{} \(\{C_{2\perp}\Theta\mathbin{\Vert} C_{23}^{''}\}\),\allowbreak{} \(\{C_{2\perp}\Theta\mathbin{\Vert} C_{2y}\}\),\allowbreak{} \(\{C_{2\perp}\Theta\mathbin{\Vert} C_{22}^{''}\}\),\allowbreak{} \(\{C_{2\perp}\Theta\mathbin{\Vert} \sigma_{d3}\}\),\allowbreak{} \(\{C_{2\perp}\Theta\mathbin{\Vert} \sigma_{x}\}\),\allowbreak{} \(\{C_{2\perp}\Theta\mathbin{\Vert} \sigma_{d2}\}\),\allowbreak{} \(\{C_{2\perp}\mathbin{\Vert} C_{23}^{'}\}\),\allowbreak{} \(\{C_{2\perp}\mathbin{\Vert} C_{2x}\}\),\allowbreak{} \(\{C_{2\perp}\mathbin{\Vert} C_{22}^{'}\}\),\allowbreak{} \(\{C_{2\perp}\mathbin{\Vert} \sigma_{v3}\}\),\allowbreak{} \(\{C_{2\perp}\mathbin{\Vert} \sigma_{y}\}\),\allowbreak{} \(\{C_{2\perp}\mathbin{\Vert} \sigma_{v2}\}\)\(\bigr\}\)}{
  \MOOJointRow{\{E\mathbin{\Vert} E\}}{(0,0,1)}{0}{0}{(0,0,0)}{(0,0,0)}
  \MOOJointRow{\{E\mathbin{\Vert} C_{23}^{''}\}}{(0,0,-1)}{0}{0}{(0,0,0)}{(0,0,0)}
}
\MOOJointClass{6}{b}{\(G_{b}=\bigl\{\)\(\{E\mathbin{\Vert} E\}\),\allowbreak{} \(\{E\mathbin{\Vert} C_{23}^{''}\}\),\allowbreak{} \(\{\Theta\mathbin{\Vert} I\}\),\allowbreak{} \(\{\Theta\mathbin{\Vert} \sigma_{v3}\}\),\allowbreak{} \(\{C_{2\perp}\Theta\mathbin{\Vert} \sigma_{z}\}\),\allowbreak{} \(\{C_{2\perp}\Theta\mathbin{\Vert} \sigma_{d3}\}\),\allowbreak{} \(\{C_{2\perp}\mathbin{\Vert} C_{2z}\}\),\allowbreak{} \(\{C_{2\perp}\mathbin{\Vert} C_{23}^{'}\}\)\(\bigr\}\)}{
  \MOOJointRow{\{E\mathbin{\Vert} E\}}{(\sqrt{3},-1,0)}{0}{B}{(0,0,0)}{(0,0,0)}
  \MOOJointRow{\{E\mathbin{\Vert} C_{3}^{+}\}}{(0,2,0)}{0}{B}{(0,0,0)}{(0,0,0)}
  \MOOJointRow{\{E\mathbin{\Vert} C_{3}^{-}\}}{(-\sqrt{3},-1,0)}{0}{B}{(0,0,0)}{(0,0,0)}
  \MOOJointRow{\{E\mathbin{\Vert} \sigma_{z}\}}{(-\sqrt{3},1,0)}{0}{-B}{(0,0,0)}{(0,0,0)}
  \MOOJointRow{\{E\mathbin{\Vert} S_{3}^{+}\}}{(0,-2,0)}{0}{-B}{(0,0,0)}{(0,0,0)}
  \MOOJointRow{\{E\mathbin{\Vert} S_{3}^{-}\}}{(\sqrt{3},1,0)}{0}{-B}{(0,0,0)}{(0,0,0)}
}
\MOOJointClass{6}{c}{\(G_{c}=\bigl\{\)\(\{E\mathbin{\Vert} E\}\),\allowbreak{} \(\{E\mathbin{\Vert} \sigma_{d3}\}\),\allowbreak{} \(\{\Theta\mathbin{\Vert} I\}\),\allowbreak{} \(\{\Theta\mathbin{\Vert} C_{23}^{'}\}\),\allowbreak{} \(\{C_{2\perp}\Theta\mathbin{\Vert} \sigma_{z}\}\),\allowbreak{} \(\{C_{2\perp}\Theta\mathbin{\Vert} C_{23}^{''}\}\),\allowbreak{} \(\{C_{2\perp}\mathbin{\Vert} C_{2z}\}\),\allowbreak{} \(\{C_{2\perp}\mathbin{\Vert} \sigma_{v3}\}\)\(\bigr\}\)}{
  \MOOJointRow{\{E\mathbin{\Vert} E\}}{(1,\sqrt{3},0)}{0}{0}{(0,0,0)}{(0,0,0)}
  \MOOJointRow{\{E\mathbin{\Vert} C_{3}^{+}\}}{(-2,0,0)}{0}{0}{(0,0,0)}{(0,0,0)}
  \MOOJointRow{\{E\mathbin{\Vert} C_{3}^{-}\}}{(1,-\sqrt{3},0)}{0}{0}{(0,0,0)}{(0,0,0)}
  \MOOJointRow{\{E\mathbin{\Vert} \sigma_{z}\}}{(-1,-\sqrt{3},0)}{0}{0}{(0,0,0)}{(0,0,0)}
  \MOOJointRow{\{E\mathbin{\Vert} S_{3}^{+}\}}{(2,0,0)}{0}{0}{(0,0,0)}{(0,0,0)}
  \MOOJointRow{\{E\mathbin{\Vert} S_{3}^{-}\}}{(-1,\sqrt{3},0)}{0}{0}{(0,0,0)}{(0,0,0)}
}
\MOOJointClass{12}{d}{\(G_{d}=\bigl\{\)\(\{E\mathbin{\Vert} E\}\),\allowbreak{} \(\{\Theta\mathbin{\Vert} I\}\),\allowbreak{} \(\{C_{2\perp}\Theta\mathbin{\Vert} \sigma_{z}\}\),\allowbreak{} \(\{C_{2\perp}\mathbin{\Vert} C_{2z}\}\)\(\bigr\}\)}{
  \MOOJointRow{\{E\mathbin{\Vert} E\}}{(n_{x},n_{y},0)}{0}{B}{(0,0,0)}{(0,0,0)}
  \MOOJointRow{\{E\mathbin{\Vert} C_{3}^{+}\}}{(\frac{-n_{x}-\sqrt{3} n_{y}}{2},\frac{\sqrt{3} n_{x}-n_{y}}{2},0)}{0}{B}{(0,0,0)}{(0,0,0)}
  \MOOJointRow{\{E\mathbin{\Vert} C_{3}^{-}\}}{(\frac{-n_{x}+\sqrt{3} n_{y}}{2},\frac{-\sqrt{3} n_{x}-n_{y}}{2},0)}{0}{B}{(0,0,0)}{(0,0,0)}
  \MOOJointRow{\{E\mathbin{\Vert} \sigma_{z}\}}{(-n_{x},-n_{y},0)}{0}{-B}{(0,0,0)}{(0,0,0)}
  \MOOJointRow{\{E\mathbin{\Vert} S_{3}^{+}\}}{(\frac{n_{x}+\sqrt{3} n_{y}}{2},\frac{-\sqrt{3} n_{x}+n_{y}}{2},0)}{0}{-B}{(0,0,0)}{(0,0,0)}
  \MOOJointRow{\{E\mathbin{\Vert} S_{3}^{-}\}}{(\frac{n_{x}-\sqrt{3} n_{y}}{2},\frac{\sqrt{3} n_{x}+n_{y}}{2},0)}{0}{-B}{(0,0,0)}{(0,0,0)}
  \MOOJointRow{\{E\mathbin{\Vert} C_{23}^{''}\}}{(\frac{n_{x}-\sqrt{3} n_{y}}{2},\frac{-\sqrt{3} n_{x}-n_{y}}{2},0)}{0}{B}{(0,0,0)}{(0,0,0)}
  \MOOJointRow{\{E\mathbin{\Vert} C_{2y}\}}{(-n_{x},n_{y},0)}{0}{B}{(0,0,0)}{(0,0,0)}
  \MOOJointRow{\{E\mathbin{\Vert} C_{22}^{''}\}}{(\frac{n_{x}+\sqrt{3} n_{y}}{2},\frac{\sqrt{3} n_{x}-n_{y}}{2},0)}{0}{B}{(0,0,0)}{(0,0,0)}
  \MOOJointRow{\{E\mathbin{\Vert} \sigma_{d3}\}}{(\frac{-n_{x}+\sqrt{3} n_{y}}{2},\frac{\sqrt{3} n_{x}+n_{y}}{2},0)}{0}{-B}{(0,0,0)}{(0,0,0)}
  \MOOJointRow{\{E\mathbin{\Vert} \sigma_{x}\}}{(n_{x},-n_{y},0)}{0}{-B}{(0,0,0)}{(0,0,0)}
  \MOOJointRow{\{E\mathbin{\Vert} \sigma_{d2}\}}{(\frac{-n_{x}-\sqrt{3} n_{y}}{2},\frac{-\sqrt{3} n_{x}+n_{y}}{2},0)}{0}{-B}{(0,0,0)}{(0,0,0)}
}
\MOOJointClass{12}{e}{\(G_{e}=\bigl\{\)\(\{E\mathbin{\Vert} E\}\),\allowbreak{} \(\{\Theta\mathbin{\Vert} I\}\),\allowbreak{} \(\{C_{2\perp}\Theta\mathbin{\Vert} C_{23}^{''}\}\),\allowbreak{} \(\{C_{2\perp}\mathbin{\Vert} \sigma_{v3}\}\)\(\bigr\}\)}{
  \MOOJointRow{\{E\mathbin{\Vert} E\}}{(n_{x},\sqrt{3} n_{x},n_{z})}{0}{0}{(0,0,0)}{(0,0,0)}
  \MOOJointRow{\{E\mathbin{\Vert} C_{3}^{+}\}}{(-2 n_{x},0,n_{z})}{0}{0}{(0,0,0)}{(0,0,0)}
  \MOOJointRow{\{E\mathbin{\Vert} C_{3}^{-}\}}{(n_{x},-\sqrt{3} n_{x},n_{z})}{0}{0}{(0,0,0)}{(0,0,0)}
  \MOOJointRow{\{E\mathbin{\Vert} \sigma_{z}\}}{(-n_{x},-\sqrt{3} n_{x},n_{z})}{0}{0}{(0,0,0)}{(0,0,0)}
  \MOOJointRow{\{E\mathbin{\Vert} S_{3}^{+}\}}{(2 n_{x},0,n_{z})}{0}{0}{(0,0,0)}{(0,0,0)}
  \MOOJointRow{\{E\mathbin{\Vert} S_{3}^{-}\}}{(-n_{x},\sqrt{3} n_{x},n_{z})}{0}{0}{(0,0,0)}{(0,0,0)}
  \MOOJointRow{\{E\mathbin{\Vert} C_{23}^{''}\}}{(-n_{x},-\sqrt{3} n_{x},-n_{z})}{0}{0}{(0,0,0)}{(0,0,0)}
  \MOOJointRow{\{E\mathbin{\Vert} C_{2y}\}}{(-n_{x},\sqrt{3} n_{x},-n_{z})}{0}{0}{(0,0,0)}{(0,0,0)}
  \MOOJointRow{\{E\mathbin{\Vert} C_{22}^{''}\}}{(2 n_{x},0,-n_{z})}{0}{0}{(0,0,0)}{(0,0,0)}
  \MOOJointRow{\{E\mathbin{\Vert} \sigma_{d3}\}}{(n_{x},\sqrt{3} n_{x},-n_{z})}{0}{0}{(0,0,0)}{(0,0,0)}
  \MOOJointRow{\{E\mathbin{\Vert} \sigma_{x}\}}{(n_{x},-\sqrt{3} n_{x},-n_{z})}{0}{0}{(0,0,0)}{(0,0,0)}
  \MOOJointRow{\{E\mathbin{\Vert} \sigma_{d2}\}}{(-2 n_{x},0,-n_{z})}{0}{0}{(0,0,0)}{(0,0,0)}
}
\MOOJointClass{12}{f}{\(G_{f}=\bigl\{\)\(\{E\mathbin{\Vert} E\}\),\allowbreak{} \(\{\Theta\mathbin{\Vert} I\}\),\allowbreak{} \(\{C_{2\perp}\Theta\mathbin{\Vert} \sigma_{d3}\}\),\allowbreak{} \(\{C_{2\perp}\mathbin{\Vert} C_{23}^{'}\}\)\(\bigr\}\)}{
  \MOOJointRow{\{E\mathbin{\Vert} E\}}{(\sqrt{3} n_{x},-n_{x},n_{z})}{0}{B}{(0,0,0)}{(0,0,0)}
  \MOOJointRow{\{E\mathbin{\Vert} C_{3}^{+}\}}{(0,2 n_{x},n_{z})}{0}{B}{(0,0,0)}{(0,0,0)}
  \MOOJointRow{\{E\mathbin{\Vert} C_{3}^{-}\}}{(-\sqrt{3} n_{x},-n_{x},n_{z})}{0}{B}{(0,0,0)}{(0,0,0)}
  \MOOJointRow{\{E\mathbin{\Vert} \sigma_{z}\}}{(-\sqrt{3} n_{x},n_{x},n_{z})}{0}{-B}{(0,0,0)}{(0,0,0)}
  \MOOJointRow{\{E\mathbin{\Vert} S_{3}^{+}\}}{(0,-2 n_{x},n_{z})}{0}{-B}{(0,0,0)}{(0,0,0)}
  \MOOJointRow{\{E\mathbin{\Vert} S_{3}^{-}\}}{(\sqrt{3} n_{x},n_{x},n_{z})}{0}{-B}{(0,0,0)}{(0,0,0)}
  \MOOJointRow{\{E\mathbin{\Vert} C_{23}^{''}\}}{(\sqrt{3} n_{x},-n_{x},-n_{z})}{0}{B}{(0,0,0)}{(0,0,0)}
  \MOOJointRow{\{E\mathbin{\Vert} C_{2y}\}}{(-\sqrt{3} n_{x},-n_{x},-n_{z})}{0}{B}{(0,0,0)}{(0,0,0)}
  \MOOJointRow{\{E\mathbin{\Vert} C_{22}^{''}\}}{(0,2 n_{x},-n_{z})}{0}{B}{(0,0,0)}{(0,0,0)}
  \MOOJointRow{\{E\mathbin{\Vert} \sigma_{d3}\}}{(-\sqrt{3} n_{x},n_{x},-n_{z})}{0}{-B}{(0,0,0)}{(0,0,0)}
  \MOOJointRow{\{E\mathbin{\Vert} \sigma_{x}\}}{(\sqrt{3} n_{x},n_{x},-n_{z})}{0}{-B}{(0,0,0)}{(0,0,0)}
  \MOOJointRow{\{E\mathbin{\Vert} \sigma_{d2}\}}{(0,-2 n_{x},-n_{z})}{0}{-B}{(0,0,0)}{(0,0,0)}
}
\MOOJointClass{24}{g}{\(G_{g}=\bigl\{\)\(\{E\mathbin{\Vert} E\}\),\allowbreak{} \(\{\Theta\mathbin{\Vert} I\}\)\(\bigr\}\)}{
  \MOOJointRow{\{E\mathbin{\Vert} E\}}{(n_{x},n_{y},n_{z})}{0}{B}{(0,0,0)}{(0,0,0)}
  \MOOJointRow{\{E\mathbin{\Vert} C_{3}^{+}\}}{(\frac{-n_{x}-\sqrt{3} n_{y}}{2},\frac{\sqrt{3} n_{x}-n_{y}}{2},n_{z})}{0}{B}{(0,0,0)}{(0,0,0)}
  \MOOJointRow{\{E\mathbin{\Vert} C_{3}^{-}\}}{(\frac{-n_{x}+\sqrt{3} n_{y}}{2},\frac{-\sqrt{3} n_{x}-n_{y}}{2},n_{z})}{0}{B}{(0,0,0)}{(0,0,0)}
  \MOOJointRow{\{E\mathbin{\Vert} \sigma_{z}\}}{(-n_{x},-n_{y},n_{z})}{0}{-B}{(0,0,0)}{(0,0,0)}
  \MOOJointRow{\{E\mathbin{\Vert} S_{3}^{+}\}}{(\frac{n_{x}+\sqrt{3} n_{y}}{2},\frac{-\sqrt{3} n_{x}+n_{y}}{2},n_{z})}{0}{-B}{(0,0,0)}{(0,0,0)}
  \MOOJointRow{\{E\mathbin{\Vert} S_{3}^{-}\}}{(\frac{n_{x}-\sqrt{3} n_{y}}{2},\frac{\sqrt{3} n_{x}+n_{y}}{2},n_{z})}{0}{-B}{(0,0,0)}{(0,0,0)}
  \MOOJointRow{\{E\mathbin{\Vert} C_{23}^{''}\}}{(\frac{n_{x}-\sqrt{3} n_{y}}{2},\frac{-\sqrt{3} n_{x}-n_{y}}{2},-n_{z})}{0}{B}{(0,0,0)}{(0,0,0)}
  \MOOJointRow{\{E\mathbin{\Vert} C_{2y}\}}{(-n_{x},n_{y},-n_{z})}{0}{B}{(0,0,0)}{(0,0,0)}
  \MOOJointRow{\{E\mathbin{\Vert} C_{22}^{''}\}}{(\frac{n_{x}+\sqrt{3} n_{y}}{2},\frac{\sqrt{3} n_{x}-n_{y}}{2},-n_{z})}{0}{B}{(0,0,0)}{(0,0,0)}
  \MOOJointRow{\{E\mathbin{\Vert} \sigma_{d3}\}}{(\frac{-n_{x}+\sqrt{3} n_{y}}{2},\frac{\sqrt{3} n_{x}+n_{y}}{2},-n_{z})}{0}{-B}{(0,0,0)}{(0,0,0)}
  \MOOJointRow{\{E\mathbin{\Vert} \sigma_{x}\}}{(n_{x},-n_{y},-n_{z})}{0}{-B}{(0,0,0)}{(0,0,0)}
  \MOOJointRow{\{E\mathbin{\Vert} \sigma_{d2}\}}{(\frac{-n_{x}-\sqrt{3} n_{y}}{2},\frac{-\sqrt{3} n_{x}+n_{y}}{2},-n_{z})}{0}{-B}{(0,0,0)}{(0,0,0)}
  \MOOJointRow{\{C_{2\perp}\Theta\mathbin{\Vert} E\}}{(-n_{x},-n_{y},-n_{z})}{0}{-B}{(0,0,0)}{(0,0,0)}
  \MOOJointRow{\{C_{2\perp}\Theta\mathbin{\Vert} C_{3}^{+}\}}{(\frac{n_{x}+\sqrt{3} n_{y}}{2},\frac{-\sqrt{3} n_{x}+n_{y}}{2},-n_{z})}{0}{-B}{(0,0,0)}{(0,0,0)}
  \MOOJointRow{\{C_{2\perp}\Theta\mathbin{\Vert} C_{3}^{-}\}}{(\frac{n_{x}-\sqrt{3} n_{y}}{2},\frac{\sqrt{3} n_{x}+n_{y}}{2},-n_{z})}{0}{-B}{(0,0,0)}{(0,0,0)}
  \MOOJointRow{\{C_{2\perp}\Theta\mathbin{\Vert} \sigma_{z}\}}{(n_{x},n_{y},-n_{z})}{0}{B}{(0,0,0)}{(0,0,0)}
  \MOOJointRow{\{C_{2\perp}\Theta\mathbin{\Vert} S_{3}^{+}\}}{(\frac{-n_{x}-\sqrt{3} n_{y}}{2},\frac{\sqrt{3} n_{x}-n_{y}}{2},-n_{z})}{0}{B}{(0,0,0)}{(0,0,0)}
  \MOOJointRow{\{C_{2\perp}\Theta\mathbin{\Vert} S_{3}^{-}\}}{(\frac{-n_{x}+\sqrt{3} n_{y}}{2},\frac{-\sqrt{3} n_{x}-n_{y}}{2},-n_{z})}{0}{B}{(0,0,0)}{(0,0,0)}
  \MOOJointRow{\{C_{2\perp}\Theta\mathbin{\Vert} C_{23}^{''}\}}{(\frac{-n_{x}+\sqrt{3} n_{y}}{2},\frac{\sqrt{3} n_{x}+n_{y}}{2},n_{z})}{0}{-B}{(0,0,0)}{(0,0,0)}
  \MOOJointRow{\{C_{2\perp}\Theta\mathbin{\Vert} C_{2y}\}}{(n_{x},-n_{y},n_{z})}{0}{-B}{(0,0,0)}{(0,0,0)}
  \MOOJointRow{\{C_{2\perp}\Theta\mathbin{\Vert} C_{22}^{''}\}}{(\frac{-n_{x}-\sqrt{3} n_{y}}{2},\frac{-\sqrt{3} n_{x}+n_{y}}{2},n_{z})}{0}{-B}{(0,0,0)}{(0,0,0)}
  \MOOJointRow{\{C_{2\perp}\Theta\mathbin{\Vert} \sigma_{d3}\}}{(\frac{n_{x}-\sqrt{3} n_{y}}{2},\frac{-\sqrt{3} n_{x}-n_{y}}{2},n_{z})}{0}{B}{(0,0,0)}{(0,0,0)}
  \MOOJointRow{\{C_{2\perp}\Theta\mathbin{\Vert} \sigma_{x}\}}{(-n_{x},n_{y},n_{z})}{0}{B}{(0,0,0)}{(0,0,0)}
  \MOOJointRow{\{C_{2\perp}\Theta\mathbin{\Vert} \sigma_{d2}\}}{(\frac{n_{x}+\sqrt{3} n_{y}}{2},\frac{\sqrt{3} n_{x}-n_{y}}{2},n_{z})}{0}{B}{(0,0,0)}{(0,0,0)}
}
\MOOJointEndTable

\MOOJointTable{Wyckoff MOOs and tensorial forms for \mbox{\texttt{191.1.2.2.L}}, \mbox{\texttt{192.1.2.2.L}}, \mbox{\texttt{193.1.2.2.L}}, \mbox{\texttt{194.1.2.2.L}}}{tab:magnetic-orientation-152,tab:moo-responses-152}
\MOOJointClass{2}{a}{\(G_{a}=\bigl\{\)\(\{E\mathbin{\Vert} E\}\),\allowbreak{} \(\{E\mathbin{\Vert} C_{3}^{+}\}\),\allowbreak{} \(\{E\mathbin{\Vert} C_{3}^{-}\}\),\allowbreak{} \(\{E\mathbin{\Vert} \sigma_{z}\}\),\allowbreak{} \(\{E\mathbin{\Vert} S_{3}^{+}\}\),\allowbreak{} \(\{E\mathbin{\Vert} S_{3}^{-}\}\),\allowbreak{} \(\{\Theta\mathbin{\Vert} C_{2z}\}\),\allowbreak{} \(\{\Theta\mathbin{\Vert} C_{6}^{-}\}\),\allowbreak{} \(\{\Theta\mathbin{\Vert} C_{6}^{+}\}\),\allowbreak{} \(\{\Theta\mathbin{\Vert} I\}\),\allowbreak{} \(\{\Theta\mathbin{\Vert} S_{6}^{-}\}\),\allowbreak{} \(\{\Theta\mathbin{\Vert} S_{6}^{+}\}\),\allowbreak{} \(\{C_{2\perp}\Theta\mathbin{\Vert} \sigma_{v3}\}\),\allowbreak{} \(\{C_{2\perp}\Theta\mathbin{\Vert} \sigma_{y}\}\),\allowbreak{} \(\{C_{2\perp}\Theta\mathbin{\Vert} \sigma_{v2}\}\),\allowbreak{} \(\{C_{2\perp}\Theta\mathbin{\Vert} C_{23}^{'}\}\),\allowbreak{} \(\{C_{2\perp}\Theta\mathbin{\Vert} C_{2x}\}\),\allowbreak{} \(\{C_{2\perp}\Theta\mathbin{\Vert} C_{22}^{'}\}\),\allowbreak{} \(\{C_{2\perp}\mathbin{\Vert} \sigma_{d3}\}\),\allowbreak{} \(\{C_{2\perp}\mathbin{\Vert} \sigma_{x}\}\),\allowbreak{} \(\{C_{2\perp}\mathbin{\Vert} \sigma_{d2}\}\),\allowbreak{} \(\{C_{2\perp}\mathbin{\Vert} C_{23}^{''}\}\),\allowbreak{} \(\{C_{2\perp}\mathbin{\Vert} C_{2y}\}\),\allowbreak{} \(\{C_{2\perp}\mathbin{\Vert} C_{22}^{''}\}\)\(\bigr\}\)}{
  \MOOJointRow{\{E\mathbin{\Vert} E\}}{(0,0,1)}{0}{0}{(0,0,0)}{(0,0,0)}
  \MOOJointRow{\{E\mathbin{\Vert} \sigma_{v3}\}}{(0,0,-1)}{0}{0}{(0,0,0)}{(0,0,0)}
}
\MOOJointClass{6}{b}{\(G_{b}=\bigl\{\)\(\{E\mathbin{\Vert} E\}\),\allowbreak{} \(\{E\mathbin{\Vert} C_{23}^{'}\}\),\allowbreak{} \(\{\Theta\mathbin{\Vert} I\}\),\allowbreak{} \(\{\Theta\mathbin{\Vert} \sigma_{d3}\}\),\allowbreak{} \(\{C_{2\perp}\Theta\mathbin{\Vert} \sigma_{z}\}\),\allowbreak{} \(\{C_{2\perp}\Theta\mathbin{\Vert} \sigma_{v3}\}\),\allowbreak{} \(\{C_{2\perp}\mathbin{\Vert} C_{2z}\}\),\allowbreak{} \(\{C_{2\perp}\mathbin{\Vert} C_{23}^{''}\}\)\(\bigr\}\)}{
  \MOOJointRow{\{E\mathbin{\Vert} E\}}{(1,\sqrt{3},0)}{0}{B}{(0,0,0)}{(0,0,0)}
  \MOOJointRow{\{E\mathbin{\Vert} C_{3}^{+}\}}{(-2,0,0)}{0}{B}{(0,0,0)}{(0,0,0)}
  \MOOJointRow{\{E\mathbin{\Vert} C_{3}^{-}\}}{(1,-\sqrt{3},0)}{0}{B}{(0,0,0)}{(0,0,0)}
  \MOOJointRow{\{E\mathbin{\Vert} \sigma_{z}\}}{(-1,-\sqrt{3},0)}{0}{-B}{(0,0,0)}{(0,0,0)}
  \MOOJointRow{\{E\mathbin{\Vert} S_{3}^{+}\}}{(2,0,0)}{0}{-B}{(0,0,0)}{(0,0,0)}
  \MOOJointRow{\{E\mathbin{\Vert} S_{3}^{-}\}}{(-1,\sqrt{3},0)}{0}{-B}{(0,0,0)}{(0,0,0)}
}
\MOOJointClass{6}{c}{\(G_{c}=\bigl\{\)\(\{E\mathbin{\Vert} E\}\),\allowbreak{} \(\{E\mathbin{\Vert} \sigma_{v3}\}\),\allowbreak{} \(\{\Theta\mathbin{\Vert} I\}\),\allowbreak{} \(\{\Theta\mathbin{\Vert} C_{23}^{''}\}\),\allowbreak{} \(\{C_{2\perp}\Theta\mathbin{\Vert} \sigma_{z}\}\),\allowbreak{} \(\{C_{2\perp}\Theta\mathbin{\Vert} C_{23}^{'}\}\),\allowbreak{} \(\{C_{2\perp}\mathbin{\Vert} C_{2z}\}\),\allowbreak{} \(\{C_{2\perp}\mathbin{\Vert} \sigma_{d3}\}\)\(\bigr\}\)}{
  \MOOJointRow{\{E\mathbin{\Vert} E\}}{(\sqrt{3},-1,0)}{0}{0}{(0,0,0)}{(0,0,0)}
  \MOOJointRow{\{E\mathbin{\Vert} C_{3}^{+}\}}{(0,2,0)}{0}{0}{(0,0,0)}{(0,0,0)}
  \MOOJointRow{\{E\mathbin{\Vert} C_{3}^{-}\}}{(-\sqrt{3},-1,0)}{0}{0}{(0,0,0)}{(0,0,0)}
  \MOOJointRow{\{E\mathbin{\Vert} \sigma_{z}\}}{(-\sqrt{3},1,0)}{0}{0}{(0,0,0)}{(0,0,0)}
  \MOOJointRow{\{E\mathbin{\Vert} S_{3}^{+}\}}{(0,-2,0)}{0}{0}{(0,0,0)}{(0,0,0)}
  \MOOJointRow{\{E\mathbin{\Vert} S_{3}^{-}\}}{(\sqrt{3},1,0)}{0}{0}{(0,0,0)}{(0,0,0)}
}
\MOOJointClass{12}{d}{\(G_{d}=\bigl\{\)\(\{E\mathbin{\Vert} E\}\),\allowbreak{} \(\{\Theta\mathbin{\Vert} I\}\),\allowbreak{} \(\{C_{2\perp}\Theta\mathbin{\Vert} \sigma_{z}\}\),\allowbreak{} \(\{C_{2\perp}\mathbin{\Vert} C_{2z}\}\)\(\bigr\}\)}{
  \MOOJointRow{\{E\mathbin{\Vert} E\}}{(n_{x},n_{y},0)}{0}{B}{(0,0,0)}{(0,0,0)}
  \MOOJointRow{\{E\mathbin{\Vert} C_{3}^{+}\}}{(\frac{-n_{x}-\sqrt{3} n_{y}}{2},\frac{\sqrt{3} n_{x}-n_{y}}{2},0)}{0}{B}{(0,0,0)}{(0,0,0)}
  \MOOJointRow{\{E\mathbin{\Vert} C_{3}^{-}\}}{(\frac{-n_{x}+\sqrt{3} n_{y}}{2},\frac{-\sqrt{3} n_{x}-n_{y}}{2},0)}{0}{B}{(0,0,0)}{(0,0,0)}
  \MOOJointRow{\{E\mathbin{\Vert} \sigma_{z}\}}{(-n_{x},-n_{y},0)}{0}{-B}{(0,0,0)}{(0,0,0)}
  \MOOJointRow{\{E\mathbin{\Vert} S_{3}^{+}\}}{(\frac{n_{x}+\sqrt{3} n_{y}}{2},\frac{-\sqrt{3} n_{x}+n_{y}}{2},0)}{0}{-B}{(0,0,0)}{(0,0,0)}
  \MOOJointRow{\{E\mathbin{\Vert} S_{3}^{-}\}}{(\frac{n_{x}-\sqrt{3} n_{y}}{2},\frac{\sqrt{3} n_{x}+n_{y}}{2},0)}{0}{-B}{(0,0,0)}{(0,0,0)}
  \MOOJointRow{\{E\mathbin{\Vert} \sigma_{v3}\}}{(\frac{n_{x}-\sqrt{3} n_{y}}{2},\frac{-\sqrt{3} n_{x}-n_{y}}{2},0)}{0}{-B}{(0,0,0)}{(0,0,0)}
  \MOOJointRow{\{E\mathbin{\Vert} \sigma_{y}\}}{(-n_{x},n_{y},0)}{0}{-B}{(0,0,0)}{(0,0,0)}
  \MOOJointRow{\{E\mathbin{\Vert} \sigma_{v2}\}}{(\frac{n_{x}+\sqrt{3} n_{y}}{2},\frac{\sqrt{3} n_{x}-n_{y}}{2},0)}{0}{-B}{(0,0,0)}{(0,0,0)}
  \MOOJointRow{\{E\mathbin{\Vert} C_{23}^{'}\}}{(\frac{-n_{x}+\sqrt{3} n_{y}}{2},\frac{\sqrt{3} n_{x}+n_{y}}{2},0)}{0}{B}{(0,0,0)}{(0,0,0)}
  \MOOJointRow{\{E\mathbin{\Vert} C_{2x}\}}{(n_{x},-n_{y},0)}{0}{B}{(0,0,0)}{(0,0,0)}
  \MOOJointRow{\{E\mathbin{\Vert} C_{22}^{'}\}}{(\frac{-n_{x}-\sqrt{3} n_{y}}{2},\frac{-\sqrt{3} n_{x}+n_{y}}{2},0)}{0}{B}{(0,0,0)}{(0,0,0)}
}
\MOOJointClass{12}{e}{\(G_{e}=\bigl\{\)\(\{E\mathbin{\Vert} E\}\),\allowbreak{} \(\{\Theta\mathbin{\Vert} I\}\),\allowbreak{} \(\{C_{2\perp}\Theta\mathbin{\Vert} C_{23}^{'}\}\),\allowbreak{} \(\{C_{2\perp}\mathbin{\Vert} \sigma_{d3}\}\)\(\bigr\}\)}{
  \MOOJointRow{\{E\mathbin{\Vert} E\}}{(\sqrt{3} n_{x},-n_{x},n_{z})}{0}{0}{(0,0,0)}{(0,0,0)}
  \MOOJointRow{\{E\mathbin{\Vert} C_{3}^{+}\}}{(0,2 n_{x},n_{z})}{0}{0}{(0,0,0)}{(0,0,0)}
  \MOOJointRow{\{E\mathbin{\Vert} C_{3}^{-}\}}{(-\sqrt{3} n_{x},-n_{x},n_{z})}{0}{0}{(0,0,0)}{(0,0,0)}
  \MOOJointRow{\{E\mathbin{\Vert} \sigma_{z}\}}{(-\sqrt{3} n_{x},n_{x},n_{z})}{0}{0}{(0,0,0)}{(0,0,0)}
  \MOOJointRow{\{E\mathbin{\Vert} S_{3}^{+}\}}{(0,-2 n_{x},n_{z})}{0}{0}{(0,0,0)}{(0,0,0)}
  \MOOJointRow{\{E\mathbin{\Vert} S_{3}^{-}\}}{(\sqrt{3} n_{x},n_{x},n_{z})}{0}{0}{(0,0,0)}{(0,0,0)}
  \MOOJointRow{\{E\mathbin{\Vert} \sigma_{v3}\}}{(\sqrt{3} n_{x},-n_{x},-n_{z})}{0}{0}{(0,0,0)}{(0,0,0)}
  \MOOJointRow{\{E\mathbin{\Vert} \sigma_{y}\}}{(-\sqrt{3} n_{x},-n_{x},-n_{z})}{0}{0}{(0,0,0)}{(0,0,0)}
  \MOOJointRow{\{E\mathbin{\Vert} \sigma_{v2}\}}{(0,2 n_{x},-n_{z})}{0}{0}{(0,0,0)}{(0,0,0)}
  \MOOJointRow{\{E\mathbin{\Vert} C_{23}^{'}\}}{(-\sqrt{3} n_{x},n_{x},-n_{z})}{0}{0}{(0,0,0)}{(0,0,0)}
  \MOOJointRow{\{E\mathbin{\Vert} C_{2x}\}}{(\sqrt{3} n_{x},n_{x},-n_{z})}{0}{0}{(0,0,0)}{(0,0,0)}
  \MOOJointRow{\{E\mathbin{\Vert} C_{22}^{'}\}}{(0,-2 n_{x},-n_{z})}{0}{0}{(0,0,0)}{(0,0,0)}
}
\MOOJointClass{12}{f}{\(G_{f}=\bigl\{\)\(\{E\mathbin{\Vert} E\}\),\allowbreak{} \(\{\Theta\mathbin{\Vert} I\}\),\allowbreak{} \(\{C_{2\perp}\Theta\mathbin{\Vert} \sigma_{v3}\}\),\allowbreak{} \(\{C_{2\perp}\mathbin{\Vert} C_{23}^{''}\}\)\(\bigr\}\)}{
  \MOOJointRow{\{E\mathbin{\Vert} E\}}{(n_{x},\sqrt{3} n_{x},n_{z})}{0}{B}{(0,0,0)}{(0,0,0)}
  \MOOJointRow{\{E\mathbin{\Vert} C_{3}^{+}\}}{(-2 n_{x},0,n_{z})}{0}{B}{(0,0,0)}{(0,0,0)}
  \MOOJointRow{\{E\mathbin{\Vert} C_{3}^{-}\}}{(n_{x},-\sqrt{3} n_{x},n_{z})}{0}{B}{(0,0,0)}{(0,0,0)}
  \MOOJointRow{\{E\mathbin{\Vert} \sigma_{z}\}}{(-n_{x},-\sqrt{3} n_{x},n_{z})}{0}{-B}{(0,0,0)}{(0,0,0)}
  \MOOJointRow{\{E\mathbin{\Vert} S_{3}^{+}\}}{(2 n_{x},0,n_{z})}{0}{-B}{(0,0,0)}{(0,0,0)}
  \MOOJointRow{\{E\mathbin{\Vert} S_{3}^{-}\}}{(-n_{x},\sqrt{3} n_{x},n_{z})}{0}{-B}{(0,0,0)}{(0,0,0)}
  \MOOJointRow{\{E\mathbin{\Vert} \sigma_{v3}\}}{(-n_{x},-\sqrt{3} n_{x},-n_{z})}{0}{-B}{(0,0,0)}{(0,0,0)}
  \MOOJointRow{\{E\mathbin{\Vert} \sigma_{y}\}}{(-n_{x},\sqrt{3} n_{x},-n_{z})}{0}{-B}{(0,0,0)}{(0,0,0)}
  \MOOJointRow{\{E\mathbin{\Vert} \sigma_{v2}\}}{(2 n_{x},0,-n_{z})}{0}{-B}{(0,0,0)}{(0,0,0)}
  \MOOJointRow{\{E\mathbin{\Vert} C_{23}^{'}\}}{(n_{x},\sqrt{3} n_{x},-n_{z})}{0}{B}{(0,0,0)}{(0,0,0)}
  \MOOJointRow{\{E\mathbin{\Vert} C_{2x}\}}{(n_{x},-\sqrt{3} n_{x},-n_{z})}{0}{B}{(0,0,0)}{(0,0,0)}
  \MOOJointRow{\{E\mathbin{\Vert} C_{22}^{'}\}}{(-2 n_{x},0,-n_{z})}{0}{B}{(0,0,0)}{(0,0,0)}
}
\MOOJointClass{24}{g}{\(G_{g}=\bigl\{\)\(\{E\mathbin{\Vert} E\}\),\allowbreak{} \(\{\Theta\mathbin{\Vert} I\}\)\(\bigr\}\)}{
  \MOOJointRow{\{E\mathbin{\Vert} E\}}{(n_{x},n_{y},n_{z})}{0}{B}{(0,0,0)}{(0,0,0)}
  \MOOJointRow{\{E\mathbin{\Vert} C_{3}^{+}\}}{(\frac{-n_{x}-\sqrt{3} n_{y}}{2},\frac{\sqrt{3} n_{x}-n_{y}}{2},n_{z})}{0}{B}{(0,0,0)}{(0,0,0)}
  \MOOJointRow{\{E\mathbin{\Vert} C_{3}^{-}\}}{(\frac{-n_{x}+\sqrt{3} n_{y}}{2},\frac{-\sqrt{3} n_{x}-n_{y}}{2},n_{z})}{0}{B}{(0,0,0)}{(0,0,0)}
  \MOOJointRow{\{E\mathbin{\Vert} \sigma_{z}\}}{(-n_{x},-n_{y},n_{z})}{0}{-B}{(0,0,0)}{(0,0,0)}
  \MOOJointRow{\{E\mathbin{\Vert} S_{3}^{+}\}}{(\frac{n_{x}+\sqrt{3} n_{y}}{2},\frac{-\sqrt{3} n_{x}+n_{y}}{2},n_{z})}{0}{-B}{(0,0,0)}{(0,0,0)}
  \MOOJointRow{\{E\mathbin{\Vert} S_{3}^{-}\}}{(\frac{n_{x}-\sqrt{3} n_{y}}{2},\frac{\sqrt{3} n_{x}+n_{y}}{2},n_{z})}{0}{-B}{(0,0,0)}{(0,0,0)}
  \MOOJointRow{\{E\mathbin{\Vert} \sigma_{v3}\}}{(\frac{n_{x}-\sqrt{3} n_{y}}{2},\frac{-\sqrt{3} n_{x}-n_{y}}{2},-n_{z})}{0}{-B}{(0,0,0)}{(0,0,0)}
  \MOOJointRow{\{E\mathbin{\Vert} \sigma_{y}\}}{(-n_{x},n_{y},-n_{z})}{0}{-B}{(0,0,0)}{(0,0,0)}
  \MOOJointRow{\{E\mathbin{\Vert} \sigma_{v2}\}}{(\frac{n_{x}+\sqrt{3} n_{y}}{2},\frac{\sqrt{3} n_{x}-n_{y}}{2},-n_{z})}{0}{-B}{(0,0,0)}{(0,0,0)}
  \MOOJointRow{\{E\mathbin{\Vert} C_{23}^{'}\}}{(\frac{-n_{x}+\sqrt{3} n_{y}}{2},\frac{\sqrt{3} n_{x}+n_{y}}{2},-n_{z})}{0}{B}{(0,0,0)}{(0,0,0)}
  \MOOJointRow{\{E\mathbin{\Vert} C_{2x}\}}{(n_{x},-n_{y},-n_{z})}{0}{B}{(0,0,0)}{(0,0,0)}
  \MOOJointRow{\{E\mathbin{\Vert} C_{22}^{'}\}}{(\frac{-n_{x}-\sqrt{3} n_{y}}{2},\frac{-\sqrt{3} n_{x}+n_{y}}{2},-n_{z})}{0}{B}{(0,0,0)}{(0,0,0)}
  \MOOJointRow{\{C_{2\perp}\Theta\mathbin{\Vert} E\}}{(-n_{x},-n_{y},-n_{z})}{0}{-B}{(0,0,0)}{(0,0,0)}
  \MOOJointRow{\{C_{2\perp}\Theta\mathbin{\Vert} C_{3}^{+}\}}{(\frac{n_{x}+\sqrt{3} n_{y}}{2},\frac{-\sqrt{3} n_{x}+n_{y}}{2},-n_{z})}{0}{-B}{(0,0,0)}{(0,0,0)}
  \MOOJointRow{\{C_{2\perp}\Theta\mathbin{\Vert} C_{3}^{-}\}}{(\frac{n_{x}-\sqrt{3} n_{y}}{2},\frac{\sqrt{3} n_{x}+n_{y}}{2},-n_{z})}{0}{-B}{(0,0,0)}{(0,0,0)}
  \MOOJointRow{\{C_{2\perp}\Theta\mathbin{\Vert} \sigma_{z}\}}{(n_{x},n_{y},-n_{z})}{0}{B}{(0,0,0)}{(0,0,0)}
  \MOOJointRow{\{C_{2\perp}\Theta\mathbin{\Vert} S_{3}^{+}\}}{(\frac{-n_{x}-\sqrt{3} n_{y}}{2},\frac{\sqrt{3} n_{x}-n_{y}}{2},-n_{z})}{0}{B}{(0,0,0)}{(0,0,0)}
  \MOOJointRow{\{C_{2\perp}\Theta\mathbin{\Vert} S_{3}^{-}\}}{(\frac{-n_{x}+\sqrt{3} n_{y}}{2},\frac{-\sqrt{3} n_{x}-n_{y}}{2},-n_{z})}{0}{B}{(0,0,0)}{(0,0,0)}
  \MOOJointRow{\{C_{2\perp}\Theta\mathbin{\Vert} \sigma_{v3}\}}{(\frac{-n_{x}+\sqrt{3} n_{y}}{2},\frac{\sqrt{3} n_{x}+n_{y}}{2},n_{z})}{0}{B}{(0,0,0)}{(0,0,0)}
  \MOOJointRow{\{C_{2\perp}\Theta\mathbin{\Vert} \sigma_{y}\}}{(n_{x},-n_{y},n_{z})}{0}{B}{(0,0,0)}{(0,0,0)}
  \MOOJointRow{\{C_{2\perp}\Theta\mathbin{\Vert} \sigma_{v2}\}}{(\frac{-n_{x}-\sqrt{3} n_{y}}{2},\frac{-\sqrt{3} n_{x}+n_{y}}{2},n_{z})}{0}{B}{(0,0,0)}{(0,0,0)}
  \MOOJointRow{\{C_{2\perp}\Theta\mathbin{\Vert} C_{23}^{'}\}}{(\frac{n_{x}-\sqrt{3} n_{y}}{2},\frac{-\sqrt{3} n_{x}-n_{y}}{2},n_{z})}{0}{-B}{(0,0,0)}{(0,0,0)}
  \MOOJointRow{\{C_{2\perp}\Theta\mathbin{\Vert} C_{2x}\}}{(-n_{x},n_{y},n_{z})}{0}{-B}{(0,0,0)}{(0,0,0)}
  \MOOJointRow{\{C_{2\perp}\Theta\mathbin{\Vert} C_{22}^{'}\}}{(\frac{n_{x}+\sqrt{3} n_{y}}{2},\frac{\sqrt{3} n_{x}-n_{y}}{2},n_{z})}{0}{-B}{(0,0,0)}{(0,0,0)}
}
\MOOJointEndTable

\MOOJointTable{Wyckoff MOOs and tensorial forms for \mbox{\texttt{191.1.2.3.L}}, \mbox{\texttt{192.1.2.3.L}}, \mbox{\texttt{193.1.2.3.L}}, \mbox{\texttt{194.1.2.3.L}}}{tab:magnetic-orientation-153,tab:moo-responses-153}
\MOOJointClass{2}{a}{\(G_{a}=\bigl\{\)\(\{E\mathbin{\Vert} E\}\),\allowbreak{} \(\{E\mathbin{\Vert} C_{3}^{+}\}\),\allowbreak{} \(\{E\mathbin{\Vert} C_{3}^{-}\}\),\allowbreak{} \(\{E\mathbin{\Vert} C_{2z}\}\),\allowbreak{} \(\{E\mathbin{\Vert} C_{6}^{-}\}\),\allowbreak{} \(\{E\mathbin{\Vert} C_{6}^{+}\}\),\allowbreak{} \(\{\Theta\mathbin{\Vert} I\}\),\allowbreak{} \(\{\Theta\mathbin{\Vert} S_{6}^{-}\}\),\allowbreak{} \(\{\Theta\mathbin{\Vert} S_{6}^{+}\}\),\allowbreak{} \(\{\Theta\mathbin{\Vert} \sigma_{z}\}\),\allowbreak{} \(\{\Theta\mathbin{\Vert} S_{3}^{+}\}\),\allowbreak{} \(\{\Theta\mathbin{\Vert} S_{3}^{-}\}\),\allowbreak{} \(\{C_{2\perp}\Theta\mathbin{\Vert} \sigma_{v3}\}\),\allowbreak{} \(\{C_{2\perp}\Theta\mathbin{\Vert} \sigma_{y}\}\),\allowbreak{} \(\{C_{2\perp}\Theta\mathbin{\Vert} \sigma_{v2}\}\),\allowbreak{} \(\{C_{2\perp}\Theta\mathbin{\Vert} \sigma_{d3}\}\),\allowbreak{} \(\{C_{2\perp}\Theta\mathbin{\Vert} \sigma_{x}\}\),\allowbreak{} \(\{C_{2\perp}\Theta\mathbin{\Vert} \sigma_{d2}\}\),\allowbreak{} \(\{C_{2\perp}\mathbin{\Vert} C_{23}^{''}\}\),\allowbreak{} \(\{C_{2\perp}\mathbin{\Vert} C_{2y}\}\),\allowbreak{} \(\{C_{2\perp}\mathbin{\Vert} C_{22}^{''}\}\),\allowbreak{} \(\{C_{2\perp}\mathbin{\Vert} C_{23}^{'}\}\),\allowbreak{} \(\{C_{2\perp}\mathbin{\Vert} C_{2x}\}\),\allowbreak{} \(\{C_{2\perp}\mathbin{\Vert} C_{22}^{'}\}\)\(\bigr\}\)}{
  \MOOJointRow{\{E\mathbin{\Vert} E\}}{(0,0,1)}{0}{B}{(0,0,0)}{(0,0,0)}
  \MOOJointRow{\{E\mathbin{\Vert} \sigma_{v3}\}}{(0,0,-1)}{0}{-B}{(0,0,0)}{(0,0,0)}
}
\MOOJointClass{6}{b}{\(G_{b}=\bigl\{\)\(\{E\mathbin{\Vert} E\}\),\allowbreak{} \(\{E\mathbin{\Vert} \sigma_{v3}\}\),\allowbreak{} \(\{\Theta\mathbin{\Vert} C_{23}^{''}\}\),\allowbreak{} \(\{\Theta\mathbin{\Vert} I\}\),\allowbreak{} \(\{C_{2\perp}\Theta\mathbin{\Vert} C_{2z}\}\),\allowbreak{} \(\{C_{2\perp}\Theta\mathbin{\Vert} \sigma_{d3}\}\),\allowbreak{} \(\{C_{2\perp}\mathbin{\Vert} C_{23}^{'}\}\),\allowbreak{} \(\{C_{2\perp}\mathbin{\Vert} \sigma_{z}\}\)\(\bigr\}\)}{
  \MOOJointRow{\{E\mathbin{\Vert} E\}}{(\sqrt{3},-1,0)}{0}{0}{(0,0,0)}{(0,0,0)}
  \MOOJointRow{\{E\mathbin{\Vert} C_{3}^{+}\}}{(0,2,0)}{0}{0}{(0,0,0)}{(0,0,0)}
  \MOOJointRow{\{E\mathbin{\Vert} C_{3}^{-}\}}{(-\sqrt{3},-1,0)}{0}{0}{(0,0,0)}{(0,0,0)}
  \MOOJointRow{\{E\mathbin{\Vert} C_{2z}\}}{(-\sqrt{3},1,0)}{0}{0}{(0,0,0)}{(0,0,0)}
  \MOOJointRow{\{E\mathbin{\Vert} C_{6}^{-}\}}{(0,-2,0)}{0}{0}{(0,0,0)}{(0,0,0)}
  \MOOJointRow{\{E\mathbin{\Vert} C_{6}^{+}\}}{(\sqrt{3},1,0)}{0}{0}{(0,0,0)}{(0,0,0)}
}
\MOOJointClass{6}{c}{\(G_{c}=\bigl\{\)\(\{E\mathbin{\Vert} E\}\),\allowbreak{} \(\{E\mathbin{\Vert} \sigma_{d3}\}\),\allowbreak{} \(\{\Theta\mathbin{\Vert} C_{23}^{'}\}\),\allowbreak{} \(\{\Theta\mathbin{\Vert} I\}\),\allowbreak{} \(\{C_{2\perp}\Theta\mathbin{\Vert} C_{2z}\}\),\allowbreak{} \(\{C_{2\perp}\Theta\mathbin{\Vert} \sigma_{v3}\}\),\allowbreak{} \(\{C_{2\perp}\mathbin{\Vert} C_{23}^{''}\}\),\allowbreak{} \(\{C_{2\perp}\mathbin{\Vert} \sigma_{z}\}\)\(\bigr\}\)}{
  \MOOJointRow{\{E\mathbin{\Vert} E\}}{(1,\sqrt{3},0)}{0}{0}{(0,0,0)}{(0,0,0)}
  \MOOJointRow{\{E\mathbin{\Vert} C_{3}^{+}\}}{(-2,0,0)}{0}{0}{(0,0,0)}{(0,0,0)}
  \MOOJointRow{\{E\mathbin{\Vert} C_{3}^{-}\}}{(1,-\sqrt{3},0)}{0}{0}{(0,0,0)}{(0,0,0)}
  \MOOJointRow{\{E\mathbin{\Vert} C_{2z}\}}{(-1,-\sqrt{3},0)}{0}{0}{(0,0,0)}{(0,0,0)}
  \MOOJointRow{\{E\mathbin{\Vert} C_{6}^{-}\}}{(2,0,0)}{0}{0}{(0,0,0)}{(0,0,0)}
  \MOOJointRow{\{E\mathbin{\Vert} C_{6}^{+}\}}{(-1,\sqrt{3},0)}{0}{0}{(0,0,0)}{(0,0,0)}
}
\MOOJointClass{12}{d}{\(G_{d}=\bigl\{\)\(\{E\mathbin{\Vert} E\}\),\allowbreak{} \(\{\Theta\mathbin{\Vert} I\}\),\allowbreak{} \(\{C_{2\perp}\Theta\mathbin{\Vert} C_{2z}\}\),\allowbreak{} \(\{C_{2\perp}\mathbin{\Vert} \sigma_{z}\}\)\(\bigr\}\)}{
  \MOOJointRow{\{E\mathbin{\Vert} E\}}{(n_{x},n_{y},0)}{0}{0}{(0,0,0)}{(0,0,0)}
  \MOOJointRow{\{E\mathbin{\Vert} C_{3}^{+}\}}{(\frac{-n_{x}-\sqrt{3} n_{y}}{2},\frac{\sqrt{3} n_{x}-n_{y}}{2},0)}{0}{0}{(0,0,0)}{(0,0,0)}
  \MOOJointRow{\{E\mathbin{\Vert} C_{3}^{-}\}}{(\frac{-n_{x}+\sqrt{3} n_{y}}{2},\frac{-\sqrt{3} n_{x}-n_{y}}{2},0)}{0}{0}{(0,0,0)}{(0,0,0)}
  \MOOJointRow{\{E\mathbin{\Vert} C_{2z}\}}{(-n_{x},-n_{y},0)}{0}{0}{(0,0,0)}{(0,0,0)}
  \MOOJointRow{\{E\mathbin{\Vert} C_{6}^{-}\}}{(\frac{n_{x}+\sqrt{3} n_{y}}{2},\frac{-\sqrt{3} n_{x}+n_{y}}{2},0)}{0}{0}{(0,0,0)}{(0,0,0)}
  \MOOJointRow{\{E\mathbin{\Vert} C_{6}^{+}\}}{(\frac{n_{x}-\sqrt{3} n_{y}}{2},\frac{\sqrt{3} n_{x}+n_{y}}{2},0)}{0}{0}{(0,0,0)}{(0,0,0)}
  \MOOJointRow{\{E\mathbin{\Vert} \sigma_{v3}\}}{(\frac{n_{x}-\sqrt{3} n_{y}}{2},\frac{-\sqrt{3} n_{x}-n_{y}}{2},0)}{0}{0}{(0,0,0)}{(0,0,0)}
  \MOOJointRow{\{E\mathbin{\Vert} \sigma_{y}\}}{(-n_{x},n_{y},0)}{0}{0}{(0,0,0)}{(0,0,0)}
  \MOOJointRow{\{E\mathbin{\Vert} \sigma_{v2}\}}{(\frac{n_{x}+\sqrt{3} n_{y}}{2},\frac{\sqrt{3} n_{x}-n_{y}}{2},0)}{0}{0}{(0,0,0)}{(0,0,0)}
  \MOOJointRow{\{E\mathbin{\Vert} \sigma_{d3}\}}{(\frac{-n_{x}+\sqrt{3} n_{y}}{2},\frac{\sqrt{3} n_{x}+n_{y}}{2},0)}{0}{0}{(0,0,0)}{(0,0,0)}
  \MOOJointRow{\{E\mathbin{\Vert} \sigma_{x}\}}{(n_{x},-n_{y},0)}{0}{0}{(0,0,0)}{(0,0,0)}
  \MOOJointRow{\{E\mathbin{\Vert} \sigma_{d2}\}}{(\frac{-n_{x}-\sqrt{3} n_{y}}{2},\frac{-\sqrt{3} n_{x}+n_{y}}{2},0)}{0}{0}{(0,0,0)}{(0,0,0)}
}
\MOOJointClass{12}{e}{\(G_{e}=\bigl\{\)\(\{E\mathbin{\Vert} E\}\),\allowbreak{} \(\{\Theta\mathbin{\Vert} I\}\),\allowbreak{} \(\{C_{2\perp}\Theta\mathbin{\Vert} \sigma_{v3}\}\),\allowbreak{} \(\{C_{2\perp}\mathbin{\Vert} C_{23}^{''}\}\)\(\bigr\}\)}{
  \MOOJointRow{\{E\mathbin{\Vert} E\}}{(n_{x},\sqrt{3} n_{x},n_{z})}{0}{B}{(0,0,0)}{(0,0,0)}
  \MOOJointRow{\{E\mathbin{\Vert} C_{3}^{+}\}}{(-2 n_{x},0,n_{z})}{0}{B}{(0,0,0)}{(0,0,0)}
  \MOOJointRow{\{E\mathbin{\Vert} C_{3}^{-}\}}{(n_{x},-\sqrt{3} n_{x},n_{z})}{0}{B}{(0,0,0)}{(0,0,0)}
  \MOOJointRow{\{E\mathbin{\Vert} C_{2z}\}}{(-n_{x},-\sqrt{3} n_{x},n_{z})}{0}{B}{(0,0,0)}{(0,0,0)}
  \MOOJointRow{\{E\mathbin{\Vert} C_{6}^{-}\}}{(2 n_{x},0,n_{z})}{0}{B}{(0,0,0)}{(0,0,0)}
  \MOOJointRow{\{E\mathbin{\Vert} C_{6}^{+}\}}{(-n_{x},\sqrt{3} n_{x},n_{z})}{0}{B}{(0,0,0)}{(0,0,0)}
  \MOOJointRow{\{E\mathbin{\Vert} \sigma_{v3}\}}{(-n_{x},-\sqrt{3} n_{x},-n_{z})}{0}{-B}{(0,0,0)}{(0,0,0)}
  \MOOJointRow{\{E\mathbin{\Vert} \sigma_{y}\}}{(-n_{x},\sqrt{3} n_{x},-n_{z})}{0}{-B}{(0,0,0)}{(0,0,0)}
  \MOOJointRow{\{E\mathbin{\Vert} \sigma_{v2}\}}{(2 n_{x},0,-n_{z})}{0}{-B}{(0,0,0)}{(0,0,0)}
  \MOOJointRow{\{E\mathbin{\Vert} \sigma_{d3}\}}{(n_{x},\sqrt{3} n_{x},-n_{z})}{0}{-B}{(0,0,0)}{(0,0,0)}
  \MOOJointRow{\{E\mathbin{\Vert} \sigma_{x}\}}{(n_{x},-\sqrt{3} n_{x},-n_{z})}{0}{-B}{(0,0,0)}{(0,0,0)}
  \MOOJointRow{\{E\mathbin{\Vert} \sigma_{d2}\}}{(-2 n_{x},0,-n_{z})}{0}{-B}{(0,0,0)}{(0,0,0)}
}
\MOOJointClass{12}{f}{\(G_{f}=\bigl\{\)\(\{E\mathbin{\Vert} E\}\),\allowbreak{} \(\{\Theta\mathbin{\Vert} I\}\),\allowbreak{} \(\{C_{2\perp}\Theta\mathbin{\Vert} \sigma_{d3}\}\),\allowbreak{} \(\{C_{2\perp}\mathbin{\Vert} C_{23}^{'}\}\)\(\bigr\}\)}{
  \MOOJointRow{\{E\mathbin{\Vert} E\}}{(\sqrt{3} n_{x},-n_{x},n_{z})}{0}{B}{(0,0,0)}{(0,0,0)}
  \MOOJointRow{\{E\mathbin{\Vert} C_{3}^{+}\}}{(0,2 n_{x},n_{z})}{0}{B}{(0,0,0)}{(0,0,0)}
  \MOOJointRow{\{E\mathbin{\Vert} C_{3}^{-}\}}{(-\sqrt{3} n_{x},-n_{x},n_{z})}{0}{B}{(0,0,0)}{(0,0,0)}
  \MOOJointRow{\{E\mathbin{\Vert} C_{2z}\}}{(-\sqrt{3} n_{x},n_{x},n_{z})}{0}{B}{(0,0,0)}{(0,0,0)}
  \MOOJointRow{\{E\mathbin{\Vert} C_{6}^{-}\}}{(0,-2 n_{x},n_{z})}{0}{B}{(0,0,0)}{(0,0,0)}
  \MOOJointRow{\{E\mathbin{\Vert} C_{6}^{+}\}}{(\sqrt{3} n_{x},n_{x},n_{z})}{0}{B}{(0,0,0)}{(0,0,0)}
  \MOOJointRow{\{E\mathbin{\Vert} \sigma_{v3}\}}{(\sqrt{3} n_{x},-n_{x},-n_{z})}{0}{-B}{(0,0,0)}{(0,0,0)}
  \MOOJointRow{\{E\mathbin{\Vert} \sigma_{y}\}}{(-\sqrt{3} n_{x},-n_{x},-n_{z})}{0}{-B}{(0,0,0)}{(0,0,0)}
  \MOOJointRow{\{E\mathbin{\Vert} \sigma_{v2}\}}{(0,2 n_{x},-n_{z})}{0}{-B}{(0,0,0)}{(0,0,0)}
  \MOOJointRow{\{E\mathbin{\Vert} \sigma_{d3}\}}{(-\sqrt{3} n_{x},n_{x},-n_{z})}{0}{-B}{(0,0,0)}{(0,0,0)}
  \MOOJointRow{\{E\mathbin{\Vert} \sigma_{x}\}}{(\sqrt{3} n_{x},n_{x},-n_{z})}{0}{-B}{(0,0,0)}{(0,0,0)}
  \MOOJointRow{\{E\mathbin{\Vert} \sigma_{d2}\}}{(0,-2 n_{x},-n_{z})}{0}{-B}{(0,0,0)}{(0,0,0)}
}
\MOOJointClass{24}{g}{\(G_{g}=\bigl\{\)\(\{E\mathbin{\Vert} E\}\),\allowbreak{} \(\{\Theta\mathbin{\Vert} I\}\)\(\bigr\}\)}{
  \MOOJointRow{\{E\mathbin{\Vert} E\}}{(n_{x},n_{y},n_{z})}{0}{B}{(0,0,0)}{(0,0,0)}
  \MOOJointRow{\{E\mathbin{\Vert} C_{3}^{+}\}}{(\frac{-n_{x}-\sqrt{3} n_{y}}{2},\frac{\sqrt{3} n_{x}-n_{y}}{2},n_{z})}{0}{B}{(0,0,0)}{(0,0,0)}
  \MOOJointRow{\{E\mathbin{\Vert} C_{3}^{-}\}}{(\frac{-n_{x}+\sqrt{3} n_{y}}{2},\frac{-\sqrt{3} n_{x}-n_{y}}{2},n_{z})}{0}{B}{(0,0,0)}{(0,0,0)}
  \MOOJointRow{\{E\mathbin{\Vert} C_{2z}\}}{(-n_{x},-n_{y},n_{z})}{0}{B}{(0,0,0)}{(0,0,0)}
  \MOOJointRow{\{E\mathbin{\Vert} C_{6}^{-}\}}{(\frac{n_{x}+\sqrt{3} n_{y}}{2},\frac{-\sqrt{3} n_{x}+n_{y}}{2},n_{z})}{0}{B}{(0,0,0)}{(0,0,0)}
  \MOOJointRow{\{E\mathbin{\Vert} C_{6}^{+}\}}{(\frac{n_{x}-\sqrt{3} n_{y}}{2},\frac{\sqrt{3} n_{x}+n_{y}}{2},n_{z})}{0}{B}{(0,0,0)}{(0,0,0)}
  \MOOJointRow{\{E\mathbin{\Vert} \sigma_{v3}\}}{(\frac{n_{x}-\sqrt{3} n_{y}}{2},\frac{-\sqrt{3} n_{x}-n_{y}}{2},-n_{z})}{0}{-B}{(0,0,0)}{(0,0,0)}
  \MOOJointRow{\{E\mathbin{\Vert} \sigma_{y}\}}{(-n_{x},n_{y},-n_{z})}{0}{-B}{(0,0,0)}{(0,0,0)}
  \MOOJointRow{\{E\mathbin{\Vert} \sigma_{v2}\}}{(\frac{n_{x}+\sqrt{3} n_{y}}{2},\frac{\sqrt{3} n_{x}-n_{y}}{2},-n_{z})}{0}{-B}{(0,0,0)}{(0,0,0)}
  \MOOJointRow{\{E\mathbin{\Vert} \sigma_{d3}\}}{(\frac{-n_{x}+\sqrt{3} n_{y}}{2},\frac{\sqrt{3} n_{x}+n_{y}}{2},-n_{z})}{0}{-B}{(0,0,0)}{(0,0,0)}
  \MOOJointRow{\{E\mathbin{\Vert} \sigma_{x}\}}{(n_{x},-n_{y},-n_{z})}{0}{-B}{(0,0,0)}{(0,0,0)}
  \MOOJointRow{\{E\mathbin{\Vert} \sigma_{d2}\}}{(\frac{-n_{x}-\sqrt{3} n_{y}}{2},\frac{-\sqrt{3} n_{x}+n_{y}}{2},-n_{z})}{0}{-B}{(0,0,0)}{(0,0,0)}
  \MOOJointRow{\{C_{2\perp}\Theta\mathbin{\Vert} E\}}{(-n_{x},-n_{y},-n_{z})}{0}{-B}{(0,0,0)}{(0,0,0)}
  \MOOJointRow{\{C_{2\perp}\Theta\mathbin{\Vert} C_{3}^{+}\}}{(\frac{n_{x}+\sqrt{3} n_{y}}{2},\frac{-\sqrt{3} n_{x}+n_{y}}{2},-n_{z})}{0}{-B}{(0,0,0)}{(0,0,0)}
  \MOOJointRow{\{C_{2\perp}\Theta\mathbin{\Vert} C_{3}^{-}\}}{(\frac{n_{x}-\sqrt{3} n_{y}}{2},\frac{\sqrt{3} n_{x}+n_{y}}{2},-n_{z})}{0}{-B}{(0,0,0)}{(0,0,0)}
  \MOOJointRow{\{C_{2\perp}\Theta\mathbin{\Vert} C_{2z}\}}{(n_{x},n_{y},-n_{z})}{0}{-B}{(0,0,0)}{(0,0,0)}
  \MOOJointRow{\{C_{2\perp}\Theta\mathbin{\Vert} C_{6}^{-}\}}{(\frac{-n_{x}-\sqrt{3} n_{y}}{2},\frac{\sqrt{3} n_{x}-n_{y}}{2},-n_{z})}{0}{-B}{(0,0,0)}{(0,0,0)}
  \MOOJointRow{\{C_{2\perp}\Theta\mathbin{\Vert} C_{6}^{+}\}}{(\frac{-n_{x}+\sqrt{3} n_{y}}{2},\frac{-\sqrt{3} n_{x}-n_{y}}{2},-n_{z})}{0}{-B}{(0,0,0)}{(0,0,0)}
  \MOOJointRow{\{C_{2\perp}\Theta\mathbin{\Vert} \sigma_{v3}\}}{(\frac{-n_{x}+\sqrt{3} n_{y}}{2},\frac{\sqrt{3} n_{x}+n_{y}}{2},n_{z})}{0}{B}{(0,0,0)}{(0,0,0)}
  \MOOJointRow{\{C_{2\perp}\Theta\mathbin{\Vert} \sigma_{y}\}}{(n_{x},-n_{y},n_{z})}{0}{B}{(0,0,0)}{(0,0,0)}
  \MOOJointRow{\{C_{2\perp}\Theta\mathbin{\Vert} \sigma_{v2}\}}{(\frac{-n_{x}-\sqrt{3} n_{y}}{2},\frac{-\sqrt{3} n_{x}+n_{y}}{2},n_{z})}{0}{B}{(0,0,0)}{(0,0,0)}
  \MOOJointRow{\{C_{2\perp}\Theta\mathbin{\Vert} \sigma_{d3}\}}{(\frac{n_{x}-\sqrt{3} n_{y}}{2},\frac{-\sqrt{3} n_{x}-n_{y}}{2},n_{z})}{0}{B}{(0,0,0)}{(0,0,0)}
  \MOOJointRow{\{C_{2\perp}\Theta\mathbin{\Vert} \sigma_{x}\}}{(-n_{x},n_{y},n_{z})}{0}{B}{(0,0,0)}{(0,0,0)}
  \MOOJointRow{\{C_{2\perp}\Theta\mathbin{\Vert} \sigma_{d2}\}}{(\frac{n_{x}+\sqrt{3} n_{y}}{2},\frac{\sqrt{3} n_{x}-n_{y}}{2},n_{z})}{0}{B}{(0,0,0)}{(0,0,0)}
}
\MOOJointEndTable

\MOOJointTable{Wyckoff MOOs and tensorial forms for \mbox{\texttt{191.1.2.4.L}}, \mbox{\texttt{192.1.2.4.L}}, \mbox{\texttt{193.1.2.4.L}}, \mbox{\texttt{194.1.2.4.L}}}{tab:magnetic-orientation-154,tab:moo-responses-154}
\MOOJointClass{2}{a}{\(G_{a}=\bigl\{\)\(\{E\mathbin{\Vert} E\}\),\allowbreak{} \(\{E\mathbin{\Vert} C_{3}^{+}\}\),\allowbreak{} \(\{E\mathbin{\Vert} C_{3}^{-}\}\),\allowbreak{} \(\{E\mathbin{\Vert} C_{2z}\}\),\allowbreak{} \(\{E\mathbin{\Vert} C_{6}^{-}\}\),\allowbreak{} \(\{E\mathbin{\Vert} C_{6}^{+}\}\),\allowbreak{} \(\{\Theta\mathbin{\Vert} I\}\),\allowbreak{} \(\{\Theta\mathbin{\Vert} S_{6}^{-}\}\),\allowbreak{} \(\{\Theta\mathbin{\Vert} S_{6}^{+}\}\),\allowbreak{} \(\{\Theta\mathbin{\Vert} \sigma_{z}\}\),\allowbreak{} \(\{\Theta\mathbin{\Vert} S_{3}^{+}\}\),\allowbreak{} \(\{\Theta\mathbin{\Vert} S_{3}^{-}\}\),\allowbreak{} \(\{C_{2\perp}\Theta\mathbin{\Vert} C_{23}^{''}\}\),\allowbreak{} \(\{C_{2\perp}\Theta\mathbin{\Vert} C_{2y}\}\),\allowbreak{} \(\{C_{2\perp}\Theta\mathbin{\Vert} C_{22}^{''}\}\),\allowbreak{} \(\{C_{2\perp}\Theta\mathbin{\Vert} C_{23}^{'}\}\),\allowbreak{} \(\{C_{2\perp}\Theta\mathbin{\Vert} C_{2x}\}\),\allowbreak{} \(\{C_{2\perp}\Theta\mathbin{\Vert} C_{22}^{'}\}\),\allowbreak{} \(\{C_{2\perp}\mathbin{\Vert} \sigma_{v3}\}\),\allowbreak{} \(\{C_{2\perp}\mathbin{\Vert} \sigma_{y}\}\),\allowbreak{} \(\{C_{2\perp}\mathbin{\Vert} \sigma_{v2}\}\),\allowbreak{} \(\{C_{2\perp}\mathbin{\Vert} \sigma_{d3}\}\),\allowbreak{} \(\{C_{2\perp}\mathbin{\Vert} \sigma_{x}\}\),\allowbreak{} \(\{C_{2\perp}\mathbin{\Vert} \sigma_{d2}\}\)\(\bigr\}\)}{
  \MOOJointRow{\{E\mathbin{\Vert} E\}}{(0,0,1)}{0}{0}{(0,0,0)}{(0,0,0)}
  \MOOJointRow{\{E\mathbin{\Vert} C_{23}^{''}\}}{(0,0,-1)}{0}{0}{(0,0,0)}{(0,0,0)}
}
\MOOJointClass{6}{b}{\(G_{b}=\bigl\{\)\(\{E\mathbin{\Vert} E\}\),\allowbreak{} \(\{E\mathbin{\Vert} C_{23}^{''}\}\),\allowbreak{} \(\{\Theta\mathbin{\Vert} I\}\),\allowbreak{} \(\{\Theta\mathbin{\Vert} \sigma_{v3}\}\),\allowbreak{} \(\{C_{2\perp}\Theta\mathbin{\Vert} C_{2z}\}\),\allowbreak{} \(\{C_{2\perp}\Theta\mathbin{\Vert} C_{23}^{'}\}\),\allowbreak{} \(\{C_{2\perp}\mathbin{\Vert} \sigma_{z}\}\),\allowbreak{} \(\{C_{2\perp}\mathbin{\Vert} \sigma_{d3}\}\)\(\bigr\}\)}{
  \MOOJointRow{\{E\mathbin{\Vert} E\}}{(\sqrt{3},-1,0)}{0}{0}{(0,0,0)}{(0,0,0)}
  \MOOJointRow{\{E\mathbin{\Vert} C_{3}^{+}\}}{(0,2,0)}{0}{0}{(0,0,0)}{(0,0,0)}
  \MOOJointRow{\{E\mathbin{\Vert} C_{3}^{-}\}}{(-\sqrt{3},-1,0)}{0}{0}{(0,0,0)}{(0,0,0)}
  \MOOJointRow{\{E\mathbin{\Vert} C_{2z}\}}{(-\sqrt{3},1,0)}{0}{0}{(0,0,0)}{(0,0,0)}
  \MOOJointRow{\{E\mathbin{\Vert} C_{6}^{-}\}}{(0,-2,0)}{0}{0}{(0,0,0)}{(0,0,0)}
  \MOOJointRow{\{E\mathbin{\Vert} C_{6}^{+}\}}{(\sqrt{3},1,0)}{0}{0}{(0,0,0)}{(0,0,0)}
}
\MOOJointClass{6}{c}{\(G_{c}=\bigl\{\)\(\{E\mathbin{\Vert} E\}\),\allowbreak{} \(\{E\mathbin{\Vert} C_{23}^{'}\}\),\allowbreak{} \(\{\Theta\mathbin{\Vert} I\}\),\allowbreak{} \(\{\Theta\mathbin{\Vert} \sigma_{d3}\}\),\allowbreak{} \(\{C_{2\perp}\Theta\mathbin{\Vert} C_{2z}\}\),\allowbreak{} \(\{C_{2\perp}\Theta\mathbin{\Vert} C_{23}^{''}\}\),\allowbreak{} \(\{C_{2\perp}\mathbin{\Vert} \sigma_{z}\}\),\allowbreak{} \(\{C_{2\perp}\mathbin{\Vert} \sigma_{v3}\}\)\(\bigr\}\)}{
  \MOOJointRow{\{E\mathbin{\Vert} E\}}{(1,\sqrt{3},0)}{0}{0}{(0,0,0)}{(0,0,0)}
  \MOOJointRow{\{E\mathbin{\Vert} C_{3}^{+}\}}{(-2,0,0)}{0}{0}{(0,0,0)}{(0,0,0)}
  \MOOJointRow{\{E\mathbin{\Vert} C_{3}^{-}\}}{(1,-\sqrt{3},0)}{0}{0}{(0,0,0)}{(0,0,0)}
  \MOOJointRow{\{E\mathbin{\Vert} C_{2z}\}}{(-1,-\sqrt{3},0)}{0}{0}{(0,0,0)}{(0,0,0)}
  \MOOJointRow{\{E\mathbin{\Vert} C_{6}^{-}\}}{(2,0,0)}{0}{0}{(0,0,0)}{(0,0,0)}
  \MOOJointRow{\{E\mathbin{\Vert} C_{6}^{+}\}}{(-1,\sqrt{3},0)}{0}{0}{(0,0,0)}{(0,0,0)}
}
\MOOJointClass{12}{d}{\(G_{d}=\bigl\{\)\(\{E\mathbin{\Vert} E\}\),\allowbreak{} \(\{\Theta\mathbin{\Vert} I\}\),\allowbreak{} \(\{C_{2\perp}\Theta\mathbin{\Vert} C_{2z}\}\),\allowbreak{} \(\{C_{2\perp}\mathbin{\Vert} \sigma_{z}\}\)\(\bigr\}\)}{
  \MOOJointRow{\{E\mathbin{\Vert} E\}}{(n_{x},n_{y},0)}{0}{0}{(0,0,0)}{(0,0,0)}
  \MOOJointRow{\{E\mathbin{\Vert} C_{3}^{+}\}}{(\frac{-n_{x}-\sqrt{3} n_{y}}{2},\frac{\sqrt{3} n_{x}-n_{y}}{2},0)}{0}{0}{(0,0,0)}{(0,0,0)}
  \MOOJointRow{\{E\mathbin{\Vert} C_{3}^{-}\}}{(\frac{-n_{x}+\sqrt{3} n_{y}}{2},\frac{-\sqrt{3} n_{x}-n_{y}}{2},0)}{0}{0}{(0,0,0)}{(0,0,0)}
  \MOOJointRow{\{E\mathbin{\Vert} C_{2z}\}}{(-n_{x},-n_{y},0)}{0}{0}{(0,0,0)}{(0,0,0)}
  \MOOJointRow{\{E\mathbin{\Vert} C_{6}^{-}\}}{(\frac{n_{x}+\sqrt{3} n_{y}}{2},\frac{-\sqrt{3} n_{x}+n_{y}}{2},0)}{0}{0}{(0,0,0)}{(0,0,0)}
  \MOOJointRow{\{E\mathbin{\Vert} C_{6}^{+}\}}{(\frac{n_{x}-\sqrt{3} n_{y}}{2},\frac{\sqrt{3} n_{x}+n_{y}}{2},0)}{0}{0}{(0,0,0)}{(0,0,0)}
  \MOOJointRow{\{E\mathbin{\Vert} C_{23}^{''}\}}{(\frac{n_{x}-\sqrt{3} n_{y}}{2},\frac{-\sqrt{3} n_{x}-n_{y}}{2},0)}{0}{0}{(0,0,0)}{(0,0,0)}
  \MOOJointRow{\{E\mathbin{\Vert} C_{2y}\}}{(-n_{x},n_{y},0)}{0}{0}{(0,0,0)}{(0,0,0)}
  \MOOJointRow{\{E\mathbin{\Vert} C_{22}^{''}\}}{(\frac{n_{x}+\sqrt{3} n_{y}}{2},\frac{\sqrt{3} n_{x}-n_{y}}{2},0)}{0}{0}{(0,0,0)}{(0,0,0)}
  \MOOJointRow{\{E\mathbin{\Vert} C_{23}^{'}\}}{(\frac{-n_{x}+\sqrt{3} n_{y}}{2},\frac{\sqrt{3} n_{x}+n_{y}}{2},0)}{0}{0}{(0,0,0)}{(0,0,0)}
  \MOOJointRow{\{E\mathbin{\Vert} C_{2x}\}}{(n_{x},-n_{y},0)}{0}{0}{(0,0,0)}{(0,0,0)}
  \MOOJointRow{\{E\mathbin{\Vert} C_{22}^{'}\}}{(\frac{-n_{x}-\sqrt{3} n_{y}}{2},\frac{-\sqrt{3} n_{x}+n_{y}}{2},0)}{0}{0}{(0,0,0)}{(0,0,0)}
}
\MOOJointClass{12}{e}{\(G_{e}=\bigl\{\)\(\{E\mathbin{\Vert} E\}\),\allowbreak{} \(\{\Theta\mathbin{\Vert} I\}\),\allowbreak{} \(\{C_{2\perp}\Theta\mathbin{\Vert} C_{23}^{''}\}\),\allowbreak{} \(\{C_{2\perp}\mathbin{\Vert} \sigma_{v3}\}\)\(\bigr\}\)}{
  \MOOJointRow{\{E\mathbin{\Vert} E\}}{(n_{x},\sqrt{3} n_{x},n_{z})}{0}{0}{(0,0,0)}{(0,0,0)}
  \MOOJointRow{\{E\mathbin{\Vert} C_{3}^{+}\}}{(-2 n_{x},0,n_{z})}{0}{0}{(0,0,0)}{(0,0,0)}
  \MOOJointRow{\{E\mathbin{\Vert} C_{3}^{-}\}}{(n_{x},-\sqrt{3} n_{x},n_{z})}{0}{0}{(0,0,0)}{(0,0,0)}
  \MOOJointRow{\{E\mathbin{\Vert} C_{2z}\}}{(-n_{x},-\sqrt{3} n_{x},n_{z})}{0}{0}{(0,0,0)}{(0,0,0)}
  \MOOJointRow{\{E\mathbin{\Vert} C_{6}^{-}\}}{(2 n_{x},0,n_{z})}{0}{0}{(0,0,0)}{(0,0,0)}
  \MOOJointRow{\{E\mathbin{\Vert} C_{6}^{+}\}}{(-n_{x},\sqrt{3} n_{x},n_{z})}{0}{0}{(0,0,0)}{(0,0,0)}
  \MOOJointRow{\{E\mathbin{\Vert} C_{23}^{''}\}}{(-n_{x},-\sqrt{3} n_{x},-n_{z})}{0}{0}{(0,0,0)}{(0,0,0)}
  \MOOJointRow{\{E\mathbin{\Vert} C_{2y}\}}{(-n_{x},\sqrt{3} n_{x},-n_{z})}{0}{0}{(0,0,0)}{(0,0,0)}
  \MOOJointRow{\{E\mathbin{\Vert} C_{22}^{''}\}}{(2 n_{x},0,-n_{z})}{0}{0}{(0,0,0)}{(0,0,0)}
  \MOOJointRow{\{E\mathbin{\Vert} C_{23}^{'}\}}{(n_{x},\sqrt{3} n_{x},-n_{z})}{0}{0}{(0,0,0)}{(0,0,0)}
  \MOOJointRow{\{E\mathbin{\Vert} C_{2x}\}}{(n_{x},-\sqrt{3} n_{x},-n_{z})}{0}{0}{(0,0,0)}{(0,0,0)}
  \MOOJointRow{\{E\mathbin{\Vert} C_{22}^{'}\}}{(-2 n_{x},0,-n_{z})}{0}{0}{(0,0,0)}{(0,0,0)}
}
\MOOJointClass{12}{f}{\(G_{f}=\bigl\{\)\(\{E\mathbin{\Vert} E\}\),\allowbreak{} \(\{\Theta\mathbin{\Vert} I\}\),\allowbreak{} \(\{C_{2\perp}\Theta\mathbin{\Vert} C_{23}^{'}\}\),\allowbreak{} \(\{C_{2\perp}\mathbin{\Vert} \sigma_{d3}\}\)\(\bigr\}\)}{
  \MOOJointRow{\{E\mathbin{\Vert} E\}}{(\sqrt{3} n_{x},-n_{x},n_{z})}{0}{0}{(0,0,0)}{(0,0,0)}
  \MOOJointRow{\{E\mathbin{\Vert} C_{3}^{+}\}}{(0,2 n_{x},n_{z})}{0}{0}{(0,0,0)}{(0,0,0)}
  \MOOJointRow{\{E\mathbin{\Vert} C_{3}^{-}\}}{(-\sqrt{3} n_{x},-n_{x},n_{z})}{0}{0}{(0,0,0)}{(0,0,0)}
  \MOOJointRow{\{E\mathbin{\Vert} C_{2z}\}}{(-\sqrt{3} n_{x},n_{x},n_{z})}{0}{0}{(0,0,0)}{(0,0,0)}
  \MOOJointRow{\{E\mathbin{\Vert} C_{6}^{-}\}}{(0,-2 n_{x},n_{z})}{0}{0}{(0,0,0)}{(0,0,0)}
  \MOOJointRow{\{E\mathbin{\Vert} C_{6}^{+}\}}{(\sqrt{3} n_{x},n_{x},n_{z})}{0}{0}{(0,0,0)}{(0,0,0)}
  \MOOJointRow{\{E\mathbin{\Vert} C_{23}^{''}\}}{(\sqrt{3} n_{x},-n_{x},-n_{z})}{0}{0}{(0,0,0)}{(0,0,0)}
  \MOOJointRow{\{E\mathbin{\Vert} C_{2y}\}}{(-\sqrt{3} n_{x},-n_{x},-n_{z})}{0}{0}{(0,0,0)}{(0,0,0)}
  \MOOJointRow{\{E\mathbin{\Vert} C_{22}^{''}\}}{(0,2 n_{x},-n_{z})}{0}{0}{(0,0,0)}{(0,0,0)}
  \MOOJointRow{\{E\mathbin{\Vert} C_{23}^{'}\}}{(-\sqrt{3} n_{x},n_{x},-n_{z})}{0}{0}{(0,0,0)}{(0,0,0)}
  \MOOJointRow{\{E\mathbin{\Vert} C_{2x}\}}{(\sqrt{3} n_{x},n_{x},-n_{z})}{0}{0}{(0,0,0)}{(0,0,0)}
  \MOOJointRow{\{E\mathbin{\Vert} C_{22}^{'}\}}{(0,-2 n_{x},-n_{z})}{0}{0}{(0,0,0)}{(0,0,0)}
}
\MOOJointClass{24}{g}{\(G_{g}=\bigl\{\)\(\{E\mathbin{\Vert} E\}\),\allowbreak{} \(\{\Theta\mathbin{\Vert} I\}\)\(\bigr\}\)}{
  \MOOJointRow{\{E\mathbin{\Vert} E\}}{(n_{x},n_{y},n_{z})}{0}{B}{(0,0,0)}{(0,0,0)}
  \MOOJointRow{\{E\mathbin{\Vert} C_{3}^{+}\}}{(\frac{-n_{x}-\sqrt{3} n_{y}}{2},\frac{\sqrt{3} n_{x}-n_{y}}{2},n_{z})}{0}{B}{(0,0,0)}{(0,0,0)}
  \MOOJointRow{\{E\mathbin{\Vert} C_{3}^{-}\}}{(\frac{-n_{x}+\sqrt{3} n_{y}}{2},\frac{-\sqrt{3} n_{x}-n_{y}}{2},n_{z})}{0}{B}{(0,0,0)}{(0,0,0)}
  \MOOJointRow{\{E\mathbin{\Vert} C_{2z}\}}{(-n_{x},-n_{y},n_{z})}{0}{B}{(0,0,0)}{(0,0,0)}
  \MOOJointRow{\{E\mathbin{\Vert} C_{6}^{-}\}}{(\frac{n_{x}+\sqrt{3} n_{y}}{2},\frac{-\sqrt{3} n_{x}+n_{y}}{2},n_{z})}{0}{B}{(0,0,0)}{(0,0,0)}
  \MOOJointRow{\{E\mathbin{\Vert} C_{6}^{+}\}}{(\frac{n_{x}-\sqrt{3} n_{y}}{2},\frac{\sqrt{3} n_{x}+n_{y}}{2},n_{z})}{0}{B}{(0,0,0)}{(0,0,0)}
  \MOOJointRow{\{E\mathbin{\Vert} C_{23}^{''}\}}{(\frac{n_{x}-\sqrt{3} n_{y}}{2},\frac{-\sqrt{3} n_{x}-n_{y}}{2},-n_{z})}{0}{B}{(0,0,0)}{(0,0,0)}
  \MOOJointRow{\{E\mathbin{\Vert} C_{2y}\}}{(-n_{x},n_{y},-n_{z})}{0}{B}{(0,0,0)}{(0,0,0)}
  \MOOJointRow{\{E\mathbin{\Vert} C_{22}^{''}\}}{(\frac{n_{x}+\sqrt{3} n_{y}}{2},\frac{\sqrt{3} n_{x}-n_{y}}{2},-n_{z})}{0}{B}{(0,0,0)}{(0,0,0)}
  \MOOJointRow{\{E\mathbin{\Vert} C_{23}^{'}\}}{(\frac{-n_{x}+\sqrt{3} n_{y}}{2},\frac{\sqrt{3} n_{x}+n_{y}}{2},-n_{z})}{0}{B}{(0,0,0)}{(0,0,0)}
  \MOOJointRow{\{E\mathbin{\Vert} C_{2x}\}}{(n_{x},-n_{y},-n_{z})}{0}{B}{(0,0,0)}{(0,0,0)}
  \MOOJointRow{\{E\mathbin{\Vert} C_{22}^{'}\}}{(\frac{-n_{x}-\sqrt{3} n_{y}}{2},\frac{-\sqrt{3} n_{x}+n_{y}}{2},-n_{z})}{0}{B}{(0,0,0)}{(0,0,0)}
  \MOOJointRow{\{C_{2\perp}\Theta\mathbin{\Vert} E\}}{(-n_{x},-n_{y},-n_{z})}{0}{-B}{(0,0,0)}{(0,0,0)}
  \MOOJointRow{\{C_{2\perp}\Theta\mathbin{\Vert} C_{3}^{+}\}}{(\frac{n_{x}+\sqrt{3} n_{y}}{2},\frac{-\sqrt{3} n_{x}+n_{y}}{2},-n_{z})}{0}{-B}{(0,0,0)}{(0,0,0)}
  \MOOJointRow{\{C_{2\perp}\Theta\mathbin{\Vert} C_{3}^{-}\}}{(\frac{n_{x}-\sqrt{3} n_{y}}{2},\frac{\sqrt{3} n_{x}+n_{y}}{2},-n_{z})}{0}{-B}{(0,0,0)}{(0,0,0)}
  \MOOJointRow{\{C_{2\perp}\Theta\mathbin{\Vert} C_{2z}\}}{(n_{x},n_{y},-n_{z})}{0}{-B}{(0,0,0)}{(0,0,0)}
  \MOOJointRow{\{C_{2\perp}\Theta\mathbin{\Vert} C_{6}^{-}\}}{(\frac{-n_{x}-\sqrt{3} n_{y}}{2},\frac{\sqrt{3} n_{x}-n_{y}}{2},-n_{z})}{0}{-B}{(0,0,0)}{(0,0,0)}
  \MOOJointRow{\{C_{2\perp}\Theta\mathbin{\Vert} C_{6}^{+}\}}{(\frac{-n_{x}+\sqrt{3} n_{y}}{2},\frac{-\sqrt{3} n_{x}-n_{y}}{2},-n_{z})}{0}{-B}{(0,0,0)}{(0,0,0)}
  \MOOJointRow{\{C_{2\perp}\Theta\mathbin{\Vert} C_{23}^{''}\}}{(\frac{-n_{x}+\sqrt{3} n_{y}}{2},\frac{\sqrt{3} n_{x}+n_{y}}{2},n_{z})}{0}{-B}{(0,0,0)}{(0,0,0)}
  \MOOJointRow{\{C_{2\perp}\Theta\mathbin{\Vert} C_{2y}\}}{(n_{x},-n_{y},n_{z})}{0}{-B}{(0,0,0)}{(0,0,0)}
  \MOOJointRow{\{C_{2\perp}\Theta\mathbin{\Vert} C_{22}^{''}\}}{(\frac{-n_{x}-\sqrt{3} n_{y}}{2},\frac{-\sqrt{3} n_{x}+n_{y}}{2},n_{z})}{0}{-B}{(0,0,0)}{(0,0,0)}
  \MOOJointRow{\{C_{2\perp}\Theta\mathbin{\Vert} C_{23}^{'}\}}{(\frac{n_{x}-\sqrt{3} n_{y}}{2},\frac{-\sqrt{3} n_{x}-n_{y}}{2},n_{z})}{0}{-B}{(0,0,0)}{(0,0,0)}
  \MOOJointRow{\{C_{2\perp}\Theta\mathbin{\Vert} C_{2x}\}}{(-n_{x},n_{y},n_{z})}{0}{-B}{(0,0,0)}{(0,0,0)}
  \MOOJointRow{\{C_{2\perp}\Theta\mathbin{\Vert} C_{22}^{'}\}}{(\frac{n_{x}+\sqrt{3} n_{y}}{2},\frac{\sqrt{3} n_{x}-n_{y}}{2},n_{z})}{0}{-B}{(0,0,0)}{(0,0,0)}
}
\MOOJointEndTable

\MOOJointTable{Wyckoff MOOs and tensorial forms for \mbox{\texttt{191.1.2.5.L}}, \mbox{\texttt{192.1.2.5.L}}, \mbox{\texttt{193.1.2.5.L}}, \mbox{\texttt{194.1.2.5.L}}}{tab:magnetic-orientation-155,tab:moo-responses-155}
\MOOJointClass{2}{a}{\(G_{a}=\bigl\{\)\(\{E\mathbin{\Vert} E\}\),\allowbreak{} \(\{E\mathbin{\Vert} C_{3}^{+}\}\),\allowbreak{} \(\{E\mathbin{\Vert} C_{3}^{-}\}\),\allowbreak{} \(\{E\mathbin{\Vert} C_{2z}\}\),\allowbreak{} \(\{E\mathbin{\Vert} C_{6}^{-}\}\),\allowbreak{} \(\{E\mathbin{\Vert} C_{6}^{+}\}\),\allowbreak{} \(\{E\mathbin{\Vert} I\}\),\allowbreak{} \(\{E\mathbin{\Vert} S_{6}^{-}\}\),\allowbreak{} \(\{E\mathbin{\Vert} S_{6}^{+}\}\),\allowbreak{} \(\{E\mathbin{\Vert} \sigma_{z}\}\),\allowbreak{} \(\{E\mathbin{\Vert} S_{3}^{+}\}\),\allowbreak{} \(\{E\mathbin{\Vert} S_{3}^{-}\}\),\allowbreak{} \(\{C_{2\perp}\mathbin{\Vert} C_{23}^{''}\}\),\allowbreak{} \(\{C_{2\perp}\mathbin{\Vert} C_{2y}\}\),\allowbreak{} \(\{C_{2\perp}\mathbin{\Vert} C_{22}^{''}\}\),\allowbreak{} \(\{C_{2\perp}\mathbin{\Vert} C_{23}^{'}\}\),\allowbreak{} \(\{C_{2\perp}\mathbin{\Vert} C_{2x}\}\),\allowbreak{} \(\{C_{2\perp}\mathbin{\Vert} C_{22}^{'}\}\),\allowbreak{} \(\{C_{2\perp}\mathbin{\Vert} \sigma_{v3}\}\),\allowbreak{} \(\{C_{2\perp}\mathbin{\Vert} \sigma_{y}\}\),\allowbreak{} \(\{C_{2\perp}\mathbin{\Vert} \sigma_{v2}\}\),\allowbreak{} \(\{C_{2\perp}\mathbin{\Vert} \sigma_{d3}\}\),\allowbreak{} \(\{C_{2\perp}\mathbin{\Vert} \sigma_{x}\}\),\allowbreak{} \(\{C_{2\perp}\mathbin{\Vert} \sigma_{d2}\}\)\(\bigr\}\)}{
  \MOOJointRow{\{E\mathbin{\Vert} E\}}{(0,0,1)}{0}{0}{(0,0,0)}{(0,0,0)}
  \MOOJointRow{\{\Theta\mathbin{\Vert} C_{23}^{''}\}}{(0,0,-1)}{0}{0}{(0,0,0)}{(0,0,0)}
}
\MOOJointClass{6}{b}{\(G_{b}=\bigl\{\)\(\{E\mathbin{\Vert} E\}\),\allowbreak{} \(\{E\mathbin{\Vert} I\}\),\allowbreak{} \(\{\Theta\mathbin{\Vert} C_{23}^{''}\}\),\allowbreak{} \(\{\Theta\mathbin{\Vert} \sigma_{v3}\}\),\allowbreak{} \(\{C_{2\perp}\Theta\mathbin{\Vert} C_{2z}\}\),\allowbreak{} \(\{C_{2\perp}\Theta\mathbin{\Vert} \sigma_{z}\}\),\allowbreak{} \(\{C_{2\perp}\mathbin{\Vert} C_{23}^{'}\}\),\allowbreak{} \(\{C_{2\perp}\mathbin{\Vert} \sigma_{d3}\}\)\(\bigr\}\)}{
  \MOOJointRow{\{E\mathbin{\Vert} E\}}{(\sqrt{3},-1,0)}{0}{0}{(0,0,0)}{(\frac{M_{1}}{\sqrt{3}},M_{1},0)}
  \MOOJointRow{\{E\mathbin{\Vert} C_{3}^{+}\}}{(0,2,0)}{0}{0}{(0,0,0)}{(\frac{-2 M_{1}}{\sqrt{3}},0,0)}
  \MOOJointRow{\{E\mathbin{\Vert} C_{3}^{-}\}}{(-\sqrt{3},-1,0)}{0}{0}{(0,0,0)}{(\frac{M_{1}}{\sqrt{3}},-M_{1},0)}
  \MOOJointRow{\{E\mathbin{\Vert} C_{2z}\}}{(-\sqrt{3},1,0)}{0}{0}{(0,0,0)}{(-\frac{M_{1}}{\sqrt{3}},-M_{1},0)}
  \MOOJointRow{\{E\mathbin{\Vert} C_{6}^{-}\}}{(0,-2,0)}{0}{0}{(0,0,0)}{(\frac{2 M_{1}}{\sqrt{3}},0,0)}
  \MOOJointRow{\{E\mathbin{\Vert} C_{6}^{+}\}}{(\sqrt{3},1,0)}{0}{0}{(0,0,0)}{(-\frac{M_{1}}{\sqrt{3}},M_{1},0)}
}
\MOOJointClass{6}{c}{\(G_{c}=\bigl\{\)\(\{E\mathbin{\Vert} E\}\),\allowbreak{} \(\{E\mathbin{\Vert} I\}\),\allowbreak{} \(\{\Theta\mathbin{\Vert} C_{23}^{'}\}\),\allowbreak{} \(\{\Theta\mathbin{\Vert} \sigma_{d3}\}\),\allowbreak{} \(\{C_{2\perp}\Theta\mathbin{\Vert} C_{2z}\}\),\allowbreak{} \(\{C_{2\perp}\Theta\mathbin{\Vert} \sigma_{z}\}\),\allowbreak{} \(\{C_{2\perp}\mathbin{\Vert} C_{23}^{''}\}\),\allowbreak{} \(\{C_{2\perp}\mathbin{\Vert} \sigma_{v3}\}\)\(\bigr\}\)}{
  \MOOJointRow{\{E\mathbin{\Vert} E\}}{(1,\sqrt{3},0)}{0}{0}{(0,0,0)}{(-\sqrt{3} M_{1},M_{1},0)}
  \MOOJointRow{\{E\mathbin{\Vert} C_{3}^{+}\}}{(-2,0,0)}{0}{0}{(0,0,0)}{(0,-2 M_{1},0)}
  \MOOJointRow{\{E\mathbin{\Vert} C_{3}^{-}\}}{(1,-\sqrt{3},0)}{0}{0}{(0,0,0)}{(\sqrt{3} M_{1},M_{1},0)}
  \MOOJointRow{\{E\mathbin{\Vert} C_{2z}\}}{(-1,-\sqrt{3},0)}{0}{0}{(0,0,0)}{(\sqrt{3} M_{1},-M_{1},0)}
  \MOOJointRow{\{E\mathbin{\Vert} C_{6}^{-}\}}{(2,0,0)}{0}{0}{(0,0,0)}{(0,2 M_{1},0)}
  \MOOJointRow{\{E\mathbin{\Vert} C_{6}^{+}\}}{(-1,\sqrt{3},0)}{0}{0}{(0,0,0)}{(-\sqrt{3} M_{1},-M_{1},0)}
}
\MOOJointClass{12}{d}{\(G_{d}=\bigl\{\)\(\{E\mathbin{\Vert} E\}\),\allowbreak{} \(\{E\mathbin{\Vert} I\}\),\allowbreak{} \(\{C_{2\perp}\Theta\mathbin{\Vert} C_{2z}\}\),\allowbreak{} \(\{C_{2\perp}\Theta\mathbin{\Vert} \sigma_{z}\}\)\(\bigr\}\)}{
  \MOOJointRow{\{E\mathbin{\Vert} E\}}{(n_{x},n_{y},0)}{0}{0}{(0,0,0)}{(M_{2},M_{1},0)}
  \MOOJointRow{\{E\mathbin{\Vert} C_{3}^{+}\}}{(\frac{-n_{x}-\sqrt{3} n_{y}}{2},\frac{\sqrt{3} n_{x}-n_{y}}{2},0)}{0}{0}{(0,0,0)}{(\frac{-\sqrt{3} M_{1}-M_{2}}{2},\frac{-M_{1}+\sqrt{3} M_{2}}{2},0)}
  \MOOJointRow{\{E\mathbin{\Vert} C_{3}^{-}\}}{(\frac{-n_{x}+\sqrt{3} n_{y}}{2},\frac{-\sqrt{3} n_{x}-n_{y}}{2},0)}{0}{0}{(0,0,0)}{(\frac{\sqrt{3} M_{1}-M_{2}}{2},\frac{-M_{1}-\sqrt{3} M_{2}}{2},0)}
  \MOOJointRow{\{E\mathbin{\Vert} C_{2z}\}}{(-n_{x},-n_{y},0)}{0}{0}{(0,0,0)}{(-M_{2},-M_{1},0)}
  \MOOJointRow{\{E\mathbin{\Vert} C_{6}^{-}\}}{(\frac{n_{x}+\sqrt{3} n_{y}}{2},\frac{-\sqrt{3} n_{x}+n_{y}}{2},0)}{0}{0}{(0,0,0)}{(\frac{\sqrt{3} M_{1}+M_{2}}{2},\frac{M_{1}-\sqrt{3} M_{2}}{2},0)}
  \MOOJointRow{\{E\mathbin{\Vert} C_{6}^{+}\}}{(\frac{n_{x}-\sqrt{3} n_{y}}{2},\frac{\sqrt{3} n_{x}+n_{y}}{2},0)}{0}{0}{(0,0,0)}{(\frac{-\sqrt{3} M_{1}+M_{2}}{2},\frac{M_{1}+\sqrt{3} M_{2}}{2},0)}
  \MOOJointRow{\{\Theta\mathbin{\Vert} C_{23}^{''}\}}{(\frac{n_{x}-\sqrt{3} n_{y}}{2},\frac{-\sqrt{3} n_{x}-n_{y}}{2},0)}{0}{0}{(0,0,0)}{(\frac{\sqrt{3} M_{1}-M_{2}}{2},\frac{M_{1}+\sqrt{3} M_{2}}{2},0)}
  \MOOJointRow{\{\Theta\mathbin{\Vert} C_{2y}\}}{(-n_{x},n_{y},0)}{0}{0}{(0,0,0)}{(M_{2},-M_{1},0)}
  \MOOJointRow{\{\Theta\mathbin{\Vert} C_{22}^{''}\}}{(\frac{n_{x}+\sqrt{3} n_{y}}{2},\frac{\sqrt{3} n_{x}-n_{y}}{2},0)}{0}{0}{(0,0,0)}{(\frac{-\sqrt{3} M_{1}-M_{2}}{2},\frac{M_{1}-\sqrt{3} M_{2}}{2},0)}
  \MOOJointRow{\{\Theta\mathbin{\Vert} C_{23}^{'}\}}{(\frac{-n_{x}+\sqrt{3} n_{y}}{2},\frac{\sqrt{3} n_{x}+n_{y}}{2},0)}{0}{0}{(0,0,0)}{(\frac{-\sqrt{3} M_{1}+M_{2}}{2},\frac{-M_{1}-\sqrt{3} M_{2}}{2},0)}
  \MOOJointRow{\{\Theta\mathbin{\Vert} C_{2x}\}}{(n_{x},-n_{y},0)}{0}{0}{(0,0,0)}{(-M_{2},M_{1},0)}
  \MOOJointRow{\{\Theta\mathbin{\Vert} C_{22}^{'}\}}{(\frac{-n_{x}-\sqrt{3} n_{y}}{2},\frac{-\sqrt{3} n_{x}+n_{y}}{2},0)}{0}{0}{(0,0,0)}{(\frac{\sqrt{3} M_{1}+M_{2}}{2},\frac{-M_{1}+\sqrt{3} M_{2}}{2},0)}
}
\MOOJointClass{12}{e}{\(G_{e}=\bigl\{\)\(\{E\mathbin{\Vert} E\}\),\allowbreak{} \(\{E\mathbin{\Vert} I\}\),\allowbreak{} \(\{C_{2\perp}\mathbin{\Vert} C_{23}^{''}\}\),\allowbreak{} \(\{C_{2\perp}\mathbin{\Vert} \sigma_{v3}\}\)\(\bigr\}\)}{
  \MOOJointRow{\{E\mathbin{\Vert} E\}}{(n_{x},\sqrt{3} n_{x},n_{z})}{0}{0}{(0,0,0)}{(-\sqrt{3} M_{1},M_{1},0)}
  \MOOJointRow{\{E\mathbin{\Vert} C_{3}^{+}\}}{(-2 n_{x},0,n_{z})}{0}{0}{(0,0,0)}{(0,-2 M_{1},0)}
  \MOOJointRow{\{E\mathbin{\Vert} C_{3}^{-}\}}{(n_{x},-\sqrt{3} n_{x},n_{z})}{0}{0}{(0,0,0)}{(\sqrt{3} M_{1},M_{1},0)}
  \MOOJointRow{\{E\mathbin{\Vert} C_{2z}\}}{(-n_{x},-\sqrt{3} n_{x},n_{z})}{0}{0}{(0,0,0)}{(\sqrt{3} M_{1},-M_{1},0)}
  \MOOJointRow{\{E\mathbin{\Vert} C_{6}^{-}\}}{(2 n_{x},0,n_{z})}{0}{0}{(0,0,0)}{(0,2 M_{1},0)}
  \MOOJointRow{\{E\mathbin{\Vert} C_{6}^{+}\}}{(-n_{x},\sqrt{3} n_{x},n_{z})}{0}{0}{(0,0,0)}{(-\sqrt{3} M_{1},-M_{1},0)}
  \MOOJointRow{\{\Theta\mathbin{\Vert} C_{23}^{''}\}}{(-n_{x},-\sqrt{3} n_{x},-n_{z})}{0}{0}{(0,0,0)}{(\sqrt{3} M_{1},-M_{1},0)}
  \MOOJointRow{\{\Theta\mathbin{\Vert} C_{2y}\}}{(-n_{x},\sqrt{3} n_{x},-n_{z})}{0}{0}{(0,0,0)}{(-\sqrt{3} M_{1},-M_{1},0)}
  \MOOJointRow{\{\Theta\mathbin{\Vert} C_{22}^{''}\}}{(2 n_{x},0,-n_{z})}{0}{0}{(0,0,0)}{(0,2 M_{1},0)}
  \MOOJointRow{\{\Theta\mathbin{\Vert} C_{23}^{'}\}}{(n_{x},\sqrt{3} n_{x},-n_{z})}{0}{0}{(0,0,0)}{(-\sqrt{3} M_{1},M_{1},0)}
  \MOOJointRow{\{\Theta\mathbin{\Vert} C_{2x}\}}{(n_{x},-\sqrt{3} n_{x},-n_{z})}{0}{0}{(0,0,0)}{(\sqrt{3} M_{1},M_{1},0)}
  \MOOJointRow{\{\Theta\mathbin{\Vert} C_{22}^{'}\}}{(-2 n_{x},0,-n_{z})}{0}{0}{(0,0,0)}{(0,-2 M_{1},0)}
}
\MOOJointClass{12}{f}{\(G_{f}=\bigl\{\)\(\{E\mathbin{\Vert} E\}\),\allowbreak{} \(\{E\mathbin{\Vert} I\}\),\allowbreak{} \(\{C_{2\perp}\mathbin{\Vert} C_{23}^{'}\}\),\allowbreak{} \(\{C_{2\perp}\mathbin{\Vert} \sigma_{d3}\}\)\(\bigr\}\)}{
  \MOOJointRow{\{E\mathbin{\Vert} E\}}{(\sqrt{3} n_{x},-n_{x},n_{z})}{0}{0}{(0,0,0)}{(\frac{M_{1}}{\sqrt{3}},M_{1},0)}
  \MOOJointRow{\{E\mathbin{\Vert} C_{3}^{+}\}}{(0,2 n_{x},n_{z})}{0}{0}{(0,0,0)}{(\frac{-2 M_{1}}{\sqrt{3}},0,0)}
  \MOOJointRow{\{E\mathbin{\Vert} C_{3}^{-}\}}{(-\sqrt{3} n_{x},-n_{x},n_{z})}{0}{0}{(0,0,0)}{(\frac{M_{1}}{\sqrt{3}},-M_{1},0)}
  \MOOJointRow{\{E\mathbin{\Vert} C_{2z}\}}{(-\sqrt{3} n_{x},n_{x},n_{z})}{0}{0}{(0,0,0)}{(-\frac{M_{1}}{\sqrt{3}},-M_{1},0)}
  \MOOJointRow{\{E\mathbin{\Vert} C_{6}^{-}\}}{(0,-2 n_{x},n_{z})}{0}{0}{(0,0,0)}{(\frac{2 M_{1}}{\sqrt{3}},0,0)}
  \MOOJointRow{\{E\mathbin{\Vert} C_{6}^{+}\}}{(\sqrt{3} n_{x},n_{x},n_{z})}{0}{0}{(0,0,0)}{(-\frac{M_{1}}{\sqrt{3}},M_{1},0)}
  \MOOJointRow{\{\Theta\mathbin{\Vert} C_{23}^{''}\}}{(\sqrt{3} n_{x},-n_{x},-n_{z})}{0}{0}{(0,0,0)}{(\frac{M_{1}}{\sqrt{3}},M_{1},0)}
  \MOOJointRow{\{\Theta\mathbin{\Vert} C_{2y}\}}{(-\sqrt{3} n_{x},-n_{x},-n_{z})}{0}{0}{(0,0,0)}{(\frac{M_{1}}{\sqrt{3}},-M_{1},0)}
  \MOOJointRow{\{\Theta\mathbin{\Vert} C_{22}^{''}\}}{(0,2 n_{x},-n_{z})}{0}{0}{(0,0,0)}{(\frac{-2 M_{1}}{\sqrt{3}},0,0)}
  \MOOJointRow{\{\Theta\mathbin{\Vert} C_{23}^{'}\}}{(-\sqrt{3} n_{x},n_{x},-n_{z})}{0}{0}{(0,0,0)}{(-\frac{M_{1}}{\sqrt{3}},-M_{1},0)}
  \MOOJointRow{\{\Theta\mathbin{\Vert} C_{2x}\}}{(\sqrt{3} n_{x},n_{x},-n_{z})}{0}{0}{(0,0,0)}{(-\frac{M_{1}}{\sqrt{3}},M_{1},0)}
  \MOOJointRow{\{\Theta\mathbin{\Vert} C_{22}^{'}\}}{(0,-2 n_{x},-n_{z})}{0}{0}{(0,0,0)}{(\frac{2 M_{1}}{\sqrt{3}},0,0)}
}
\MOOJointClass{24}{g}{\(G_{g}=\bigl\{\)\(\{E\mathbin{\Vert} E\}\),\allowbreak{} \(\{E\mathbin{\Vert} I\}\)\(\bigr\}\)}{
  \MOOJointRow{\{E\mathbin{\Vert} E\}}{(n_{x},n_{y},n_{z})}{0}{0}{(0,0,0)}{(M_{3},M_{2},M_{1})}
  \MOOJointRow{\{E\mathbin{\Vert} C_{3}^{+}\}}{(\frac{-n_{x}-\sqrt{3} n_{y}}{2},\frac{\sqrt{3} n_{x}-n_{y}}{2},n_{z})}{0}{0}{(0,0,0)}{(\frac{-\sqrt{3} M_{2}-M_{3}}{2},\frac{-M_{2}+\sqrt{3} M_{3}}{2},M_{1})}
  \MOOJointRow{\{E\mathbin{\Vert} C_{3}^{-}\}}{(\frac{-n_{x}+\sqrt{3} n_{y}}{2},\frac{-\sqrt{3} n_{x}-n_{y}}{2},n_{z})}{0}{0}{(0,0,0)}{(\frac{\sqrt{3} M_{2}-M_{3}}{2},\frac{-M_{2}-\sqrt{3} M_{3}}{2},M_{1})}
  \MOOJointRow{\{E\mathbin{\Vert} C_{2z}\}}{(-n_{x},-n_{y},n_{z})}{0}{0}{(0,0,0)}{(-M_{3},-M_{2},M_{1})}
  \MOOJointRow{\{E\mathbin{\Vert} C_{6}^{-}\}}{(\frac{n_{x}+\sqrt{3} n_{y}}{2},\frac{-\sqrt{3} n_{x}+n_{y}}{2},n_{z})}{0}{0}{(0,0,0)}{(\frac{\sqrt{3} M_{2}+M_{3}}{2},\frac{M_{2}-\sqrt{3} M_{3}}{2},M_{1})}
  \MOOJointRow{\{E\mathbin{\Vert} C_{6}^{+}\}}{(\frac{n_{x}-\sqrt{3} n_{y}}{2},\frac{\sqrt{3} n_{x}+n_{y}}{2},n_{z})}{0}{0}{(0,0,0)}{(\frac{-\sqrt{3} M_{2}+M_{3}}{2},\frac{M_{2}+\sqrt{3} M_{3}}{2},M_{1})}
  \MOOJointRow{\{\Theta\mathbin{\Vert} C_{23}^{''}\}}{(\frac{n_{x}-\sqrt{3} n_{y}}{2},\frac{-\sqrt{3} n_{x}-n_{y}}{2},-n_{z})}{0}{0}{(0,0,0)}{(\frac{\sqrt{3} M_{2}-M_{3}}{2},\frac{M_{2}+\sqrt{3} M_{3}}{2},M_{1})}
  \MOOJointRow{\{\Theta\mathbin{\Vert} C_{2y}\}}{(-n_{x},n_{y},-n_{z})}{0}{0}{(0,0,0)}{(M_{3},-M_{2},M_{1})}
  \MOOJointRow{\{\Theta\mathbin{\Vert} C_{22}^{''}\}}{(\frac{n_{x}+\sqrt{3} n_{y}}{2},\frac{\sqrt{3} n_{x}-n_{y}}{2},-n_{z})}{0}{0}{(0,0,0)}{(\frac{-\sqrt{3} M_{2}-M_{3}}{2},\frac{M_{2}-\sqrt{3} M_{3}}{2},M_{1})}
  \MOOJointRow{\{\Theta\mathbin{\Vert} C_{23}^{'}\}}{(\frac{-n_{x}+\sqrt{3} n_{y}}{2},\frac{\sqrt{3} n_{x}+n_{y}}{2},-n_{z})}{0}{0}{(0,0,0)}{(\frac{-\sqrt{3} M_{2}+M_{3}}{2},\frac{-M_{2}-\sqrt{3} M_{3}}{2},M_{1})}
  \MOOJointRow{\{\Theta\mathbin{\Vert} C_{2x}\}}{(n_{x},-n_{y},-n_{z})}{0}{0}{(0,0,0)}{(-M_{3},M_{2},M_{1})}
  \MOOJointRow{\{\Theta\mathbin{\Vert} C_{22}^{'}\}}{(\frac{-n_{x}-\sqrt{3} n_{y}}{2},\frac{-\sqrt{3} n_{x}+n_{y}}{2},-n_{z})}{0}{0}{(0,0,0)}{(\frac{\sqrt{3} M_{2}+M_{3}}{2},\frac{-M_{2}+\sqrt{3} M_{3}}{2},M_{1})}
  \MOOJointRow{\{C_{2\perp}\Theta\mathbin{\Vert} E\}}{(-n_{x},-n_{y},-n_{z})}{0}{0}{(0,0,0)}{(-M_{3},-M_{2},-M_{1})}
  \MOOJointRow{\{C_{2\perp}\Theta\mathbin{\Vert} C_{3}^{+}\}}{(\frac{n_{x}+\sqrt{3} n_{y}}{2},\frac{-\sqrt{3} n_{x}+n_{y}}{2},-n_{z})}{0}{0}{(0,0,0)}{(\frac{\sqrt{3} M_{2}+M_{3}}{2},\frac{M_{2}-\sqrt{3} M_{3}}{2},-M_{1})}
  \MOOJointRow{\{C_{2\perp}\Theta\mathbin{\Vert} C_{3}^{-}\}}{(\frac{n_{x}-\sqrt{3} n_{y}}{2},\frac{\sqrt{3} n_{x}+n_{y}}{2},-n_{z})}{0}{0}{(0,0,0)}{(\frac{-\sqrt{3} M_{2}+M_{3}}{2},\frac{M_{2}+\sqrt{3} M_{3}}{2},-M_{1})}
  \MOOJointRow{\{C_{2\perp}\Theta\mathbin{\Vert} C_{2z}\}}{(n_{x},n_{y},-n_{z})}{0}{0}{(0,0,0)}{(M_{3},M_{2},-M_{1})}
  \MOOJointRow{\{C_{2\perp}\Theta\mathbin{\Vert} C_{6}^{-}\}}{(\frac{-n_{x}-\sqrt{3} n_{y}}{2},\frac{\sqrt{3} n_{x}-n_{y}}{2},-n_{z})}{0}{0}{(0,0,0)}{(\frac{-\sqrt{3} M_{2}-M_{3}}{2},\frac{-M_{2}+\sqrt{3} M_{3}}{2},-M_{1})}
  \MOOJointRow{\{C_{2\perp}\Theta\mathbin{\Vert} C_{6}^{+}\}}{(\frac{-n_{x}+\sqrt{3} n_{y}}{2},\frac{-\sqrt{3} n_{x}-n_{y}}{2},-n_{z})}{0}{0}{(0,0,0)}{(\frac{\sqrt{3} M_{2}-M_{3}}{2},\frac{-M_{2}-\sqrt{3} M_{3}}{2},-M_{1})}
  \MOOJointRow{\{C_{2\perp}\mathbin{\Vert} C_{23}^{''}\}}{(\frac{-n_{x}+\sqrt{3} n_{y}}{2},\frac{\sqrt{3} n_{x}+n_{y}}{2},n_{z})}{0}{0}{(0,0,0)}{(\frac{-\sqrt{3} M_{2}+M_{3}}{2},\frac{-M_{2}-\sqrt{3} M_{3}}{2},-M_{1})}
  \MOOJointRow{\{C_{2\perp}\mathbin{\Vert} C_{2y}\}}{(n_{x},-n_{y},n_{z})}{0}{0}{(0,0,0)}{(-M_{3},M_{2},-M_{1})}
  \MOOJointRow{\{C_{2\perp}\mathbin{\Vert} C_{22}^{''}\}}{(\frac{-n_{x}-\sqrt{3} n_{y}}{2},\frac{-\sqrt{3} n_{x}+n_{y}}{2},n_{z})}{0}{0}{(0,0,0)}{(\frac{\sqrt{3} M_{2}+M_{3}}{2},\frac{-M_{2}+\sqrt{3} M_{3}}{2},-M_{1})}
  \MOOJointRow{\{C_{2\perp}\mathbin{\Vert} C_{23}^{'}\}}{(\frac{n_{x}-\sqrt{3} n_{y}}{2},\frac{-\sqrt{3} n_{x}-n_{y}}{2},n_{z})}{0}{0}{(0,0,0)}{(\frac{\sqrt{3} M_{2}-M_{3}}{2},\frac{M_{2}+\sqrt{3} M_{3}}{2},-M_{1})}
  \MOOJointRow{\{C_{2\perp}\mathbin{\Vert} C_{2x}\}}{(-n_{x},n_{y},n_{z})}{0}{0}{(0,0,0)}{(M_{3},-M_{2},-M_{1})}
  \MOOJointRow{\{C_{2\perp}\mathbin{\Vert} C_{22}^{'}\}}{(\frac{n_{x}+\sqrt{3} n_{y}}{2},\frac{\sqrt{3} n_{x}-n_{y}}{2},n_{z})}{0}{0}{(0,0,0)}{(\frac{-\sqrt{3} M_{2}-M_{3}}{2},\frac{M_{2}-\sqrt{3} M_{3}}{2},-M_{1})}
}
\MOOJointEndTable

\MOOJointTable{Wyckoff MOOs and tensorial forms for \mbox{\texttt{191.1.2.6.L}}, \mbox{\texttt{192.1.2.6.L}}, \mbox{\texttt{193.1.2.6.L}}, \mbox{\texttt{194.1.2.6.L}}}{tab:magnetic-orientation-156,tab:moo-responses-156}
\MOOJointClass{2}{a}{\(G_{a}=\bigl\{\)\(\{E\mathbin{\Vert} E\}\),\allowbreak{} \(\{E\mathbin{\Vert} C_{3}^{+}\}\),\allowbreak{} \(\{E\mathbin{\Vert} C_{3}^{-}\}\),\allowbreak{} \(\{E\mathbin{\Vert} I\}\),\allowbreak{} \(\{E\mathbin{\Vert} S_{6}^{-}\}\),\allowbreak{} \(\{E\mathbin{\Vert} S_{6}^{+}\}\),\allowbreak{} \(\{\Theta\mathbin{\Vert} C_{2z}\}\),\allowbreak{} \(\{\Theta\mathbin{\Vert} C_{6}^{-}\}\),\allowbreak{} \(\{\Theta\mathbin{\Vert} C_{6}^{+}\}\),\allowbreak{} \(\{\Theta\mathbin{\Vert} \sigma_{z}\}\),\allowbreak{} \(\{\Theta\mathbin{\Vert} S_{3}^{+}\}\),\allowbreak{} \(\{\Theta\mathbin{\Vert} S_{3}^{-}\}\),\allowbreak{} \(\{C_{2\perp}\Theta\mathbin{\Vert} C_{23}^{''}\}\),\allowbreak{} \(\{C_{2\perp}\Theta\mathbin{\Vert} C_{2y}\}\),\allowbreak{} \(\{C_{2\perp}\Theta\mathbin{\Vert} C_{22}^{''}\}\),\allowbreak{} \(\{C_{2\perp}\Theta\mathbin{\Vert} \sigma_{v3}\}\),\allowbreak{} \(\{C_{2\perp}\Theta\mathbin{\Vert} \sigma_{y}\}\),\allowbreak{} \(\{C_{2\perp}\Theta\mathbin{\Vert} \sigma_{v2}\}\),\allowbreak{} \(\{C_{2\perp}\mathbin{\Vert} C_{23}^{'}\}\),\allowbreak{} \(\{C_{2\perp}\mathbin{\Vert} C_{2x}\}\),\allowbreak{} \(\{C_{2\perp}\mathbin{\Vert} C_{22}^{'}\}\),\allowbreak{} \(\{C_{2\perp}\mathbin{\Vert} \sigma_{d3}\}\),\allowbreak{} \(\{C_{2\perp}\mathbin{\Vert} \sigma_{x}\}\),\allowbreak{} \(\{C_{2\perp}\mathbin{\Vert} \sigma_{d2}\}\)\(\bigr\}\)}{
  \MOOJointRow{\{E\mathbin{\Vert} E\}}{(0,0,1)}{0}{0}{(0,0,0)}{(0,0,0)}
  \MOOJointRow{\{E\mathbin{\Vert} C_{23}^{''}\}}{(0,0,-1)}{0}{0}{(0,0,0)}{(0,0,0)}
}
\MOOJointClass{6}{b}{\(G_{b}=\bigl\{\)\(\{E\mathbin{\Vert} E\}\),\allowbreak{} \(\{E\mathbin{\Vert} C_{23}^{''}\}\),\allowbreak{} \(\{E\mathbin{\Vert} I\}\),\allowbreak{} \(\{E\mathbin{\Vert} \sigma_{v3}\}\),\allowbreak{} \(\{C_{2\perp}\mathbin{\Vert} C_{2z}\}\),\allowbreak{} \(\{C_{2\perp}\mathbin{\Vert} C_{23}^{'}\}\),\allowbreak{} \(\{C_{2\perp}\mathbin{\Vert} \sigma_{z}\}\),\allowbreak{} \(\{C_{2\perp}\mathbin{\Vert} \sigma_{d3}\}\)\(\bigr\}\)}{
  \MOOJointRow{\{E\mathbin{\Vert} E\}}{(\sqrt{3},-1,0)}{0}{0}{(0,0,0)}{(0,0,0)}
  \MOOJointRow{\{E\mathbin{\Vert} C_{3}^{+}\}}{(0,2,0)}{0}{0}{(0,0,0)}{(0,0,0)}
  \MOOJointRow{\{E\mathbin{\Vert} C_{3}^{-}\}}{(-\sqrt{3},-1,0)}{0}{0}{(0,0,0)}{(0,0,0)}
  \MOOJointRow{\{\Theta\mathbin{\Vert} C_{2z}\}}{(-\sqrt{3},1,0)}{0}{0}{(0,0,0)}{(0,0,0)}
  \MOOJointRow{\{\Theta\mathbin{\Vert} C_{6}^{-}\}}{(0,-2,0)}{0}{0}{(0,0,0)}{(0,0,0)}
  \MOOJointRow{\{\Theta\mathbin{\Vert} C_{6}^{+}\}}{(\sqrt{3},1,0)}{0}{0}{(0,0,0)}{(0,0,0)}
}
\MOOJointClass{6}{c}{\(G_{c}=\bigl\{\)\(\{E\mathbin{\Vert} E\}\),\allowbreak{} \(\{E\mathbin{\Vert} I\}\),\allowbreak{} \(\{\Theta\mathbin{\Vert} C_{23}^{'}\}\),\allowbreak{} \(\{\Theta\mathbin{\Vert} \sigma_{d3}\}\),\allowbreak{} \(\{C_{2\perp}\Theta\mathbin{\Vert} C_{23}^{''}\}\),\allowbreak{} \(\{C_{2\perp}\Theta\mathbin{\Vert} \sigma_{v3}\}\),\allowbreak{} \(\{C_{2\perp}\mathbin{\Vert} C_{2z}\}\),\allowbreak{} \(\{C_{2\perp}\mathbin{\Vert} \sigma_{z}\}\)\(\bigr\}\)}{
  \MOOJointRow{\{E\mathbin{\Vert} E\}}{(1,\sqrt{3},0)}{0}{0}{(0,0,0)}{(0,0,M_{1})}
  \MOOJointRow{\{E\mathbin{\Vert} C_{3}^{+}\}}{(-2,0,0)}{0}{0}{(0,0,0)}{(0,0,M_{1})}
  \MOOJointRow{\{E\mathbin{\Vert} C_{3}^{-}\}}{(1,-\sqrt{3},0)}{0}{0}{(0,0,0)}{(0,0,M_{1})}
  \MOOJointRow{\{E\mathbin{\Vert} C_{23}^{''}\}}{(-1,-\sqrt{3},0)}{0}{0}{(0,0,0)}{(0,0,-M_{1})}
  \MOOJointRow{\{E\mathbin{\Vert} C_{2y}\}}{(-1,\sqrt{3},0)}{0}{0}{(0,0,0)}{(0,0,-M_{1})}
  \MOOJointRow{\{E\mathbin{\Vert} C_{22}^{''}\}}{(2,0,0)}{0}{0}{(0,0,0)}{(0,0,-M_{1})}
}
\MOOJointClass{12}{d}{\(G_{d}=\bigl\{\)\(\{E\mathbin{\Vert} E\}\),\allowbreak{} \(\{E\mathbin{\Vert} I\}\),\allowbreak{} \(\{C_{2\perp}\mathbin{\Vert} C_{2z}\}\),\allowbreak{} \(\{C_{2\perp}\mathbin{\Vert} \sigma_{z}\}\)\(\bigr\}\)}{
  \MOOJointRow{\{E\mathbin{\Vert} E\}}{(n_{x},n_{y},0)}{0}{0}{(0,0,0)}{(0,0,M_{1})}
  \MOOJointRow{\{E\mathbin{\Vert} C_{3}^{+}\}}{(\frac{-n_{x}-\sqrt{3} n_{y}}{2},\frac{\sqrt{3} n_{x}-n_{y}}{2},0)}{0}{0}{(0,0,0)}{(0,0,M_{1})}
  \MOOJointRow{\{E\mathbin{\Vert} C_{3}^{-}\}}{(\frac{-n_{x}+\sqrt{3} n_{y}}{2},\frac{-\sqrt{3} n_{x}-n_{y}}{2},0)}{0}{0}{(0,0,0)}{(0,0,M_{1})}
  \MOOJointRow{\{E\mathbin{\Vert} C_{23}^{''}\}}{(\frac{n_{x}-\sqrt{3} n_{y}}{2},\frac{-\sqrt{3} n_{x}-n_{y}}{2},0)}{0}{0}{(0,0,0)}{(0,0,-M_{1})}
  \MOOJointRow{\{E\mathbin{\Vert} C_{2y}\}}{(-n_{x},n_{y},0)}{0}{0}{(0,0,0)}{(0,0,-M_{1})}
  \MOOJointRow{\{E\mathbin{\Vert} C_{22}^{''}\}}{(\frac{n_{x}+\sqrt{3} n_{y}}{2},\frac{\sqrt{3} n_{x}-n_{y}}{2},0)}{0}{0}{(0,0,0)}{(0,0,-M_{1})}
  \MOOJointRow{\{\Theta\mathbin{\Vert} C_{2z}\}}{(-n_{x},-n_{y},0)}{0}{0}{(0,0,0)}{(0,0,-M_{1})}
  \MOOJointRow{\{\Theta\mathbin{\Vert} C_{6}^{-}\}}{(\frac{n_{x}+\sqrt{3} n_{y}}{2},\frac{-\sqrt{3} n_{x}+n_{y}}{2},0)}{0}{0}{(0,0,0)}{(0,0,-M_{1})}
  \MOOJointRow{\{\Theta\mathbin{\Vert} C_{6}^{+}\}}{(\frac{n_{x}-\sqrt{3} n_{y}}{2},\frac{\sqrt{3} n_{x}+n_{y}}{2},0)}{0}{0}{(0,0,0)}{(0,0,-M_{1})}
  \MOOJointRow{\{\Theta\mathbin{\Vert} C_{23}^{'}\}}{(\frac{-n_{x}+\sqrt{3} n_{y}}{2},\frac{\sqrt{3} n_{x}+n_{y}}{2},0)}{0}{0}{(0,0,0)}{(0,0,M_{1})}
  \MOOJointRow{\{\Theta\mathbin{\Vert} C_{2x}\}}{(n_{x},-n_{y},0)}{0}{0}{(0,0,0)}{(0,0,M_{1})}
  \MOOJointRow{\{\Theta\mathbin{\Vert} C_{22}^{'}\}}{(\frac{-n_{x}-\sqrt{3} n_{y}}{2},\frac{-\sqrt{3} n_{x}+n_{y}}{2},0)}{0}{0}{(0,0,0)}{(0,0,M_{1})}
}
\MOOJointClass{12}{e}{\(G_{e}=\bigl\{\)\(\{E\mathbin{\Vert} E\}\),\allowbreak{} \(\{E\mathbin{\Vert} I\}\),\allowbreak{} \(\{C_{2\perp}\Theta\mathbin{\Vert} C_{23}^{''}\}\),\allowbreak{} \(\{C_{2\perp}\Theta\mathbin{\Vert} \sigma_{v3}\}\)\(\bigr\}\)}{
  \MOOJointRow{\{E\mathbin{\Vert} E\}}{(n_{x},\sqrt{3} n_{x},n_{z})}{0}{0}{(0,0,0)}{(\frac{M_{2}}{\sqrt{3}},M_{2},M_{1})}
  \MOOJointRow{\{E\mathbin{\Vert} C_{3}^{+}\}}{(-2 n_{x},0,n_{z})}{0}{0}{(0,0,0)}{(\frac{-2 M_{2}}{\sqrt{3}},0,M_{1})}
  \MOOJointRow{\{E\mathbin{\Vert} C_{3}^{-}\}}{(n_{x},-\sqrt{3} n_{x},n_{z})}{0}{0}{(0,0,0)}{(\frac{M_{2}}{\sqrt{3}},-M_{2},M_{1})}
  \MOOJointRow{\{E\mathbin{\Vert} C_{23}^{''}\}}{(-n_{x},-\sqrt{3} n_{x},-n_{z})}{0}{0}{(0,0,0)}{(-\frac{M_{2}}{\sqrt{3}},-M_{2},-M_{1})}
  \MOOJointRow{\{E\mathbin{\Vert} C_{2y}\}}{(-n_{x},\sqrt{3} n_{x},-n_{z})}{0}{0}{(0,0,0)}{(-\frac{M_{2}}{\sqrt{3}},M_{2},-M_{1})}
  \MOOJointRow{\{E\mathbin{\Vert} C_{22}^{''}\}}{(2 n_{x},0,-n_{z})}{0}{0}{(0,0,0)}{(\frac{2 M_{2}}{\sqrt{3}},0,-M_{1})}
  \MOOJointRow{\{\Theta\mathbin{\Vert} C_{2z}\}}{(-n_{x},-\sqrt{3} n_{x},n_{z})}{0}{0}{(0,0,0)}{(\frac{M_{2}}{\sqrt{3}},M_{2},-M_{1})}
  \MOOJointRow{\{\Theta\mathbin{\Vert} C_{6}^{-}\}}{(2 n_{x},0,n_{z})}{0}{0}{(0,0,0)}{(\frac{-2 M_{2}}{\sqrt{3}},0,-M_{1})}
  \MOOJointRow{\{\Theta\mathbin{\Vert} C_{6}^{+}\}}{(-n_{x},\sqrt{3} n_{x},n_{z})}{0}{0}{(0,0,0)}{(\frac{M_{2}}{\sqrt{3}},-M_{2},-M_{1})}
  \MOOJointRow{\{\Theta\mathbin{\Vert} C_{23}^{'}\}}{(n_{x},\sqrt{3} n_{x},-n_{z})}{0}{0}{(0,0,0)}{(-\frac{M_{2}}{\sqrt{3}},-M_{2},M_{1})}
  \MOOJointRow{\{\Theta\mathbin{\Vert} C_{2x}\}}{(n_{x},-\sqrt{3} n_{x},-n_{z})}{0}{0}{(0,0,0)}{(-\frac{M_{2}}{\sqrt{3}},M_{2},M_{1})}
  \MOOJointRow{\{\Theta\mathbin{\Vert} C_{22}^{'}\}}{(-2 n_{x},0,-n_{z})}{0}{0}{(0,0,0)}{(\frac{2 M_{2}}{\sqrt{3}},0,M_{1})}
}
\MOOJointClass{12}{f}{\(G_{f}=\bigl\{\)\(\{E\mathbin{\Vert} E\}\),\allowbreak{} \(\{E\mathbin{\Vert} I\}\),\allowbreak{} \(\{C_{2\perp}\mathbin{\Vert} C_{23}^{'}\}\),\allowbreak{} \(\{C_{2\perp}\mathbin{\Vert} \sigma_{d3}\}\)\(\bigr\}\)}{
  \MOOJointRow{\{E\mathbin{\Vert} E\}}{(\sqrt{3} n_{x},-n_{x},n_{z})}{0}{0}{(0,0,0)}{(\frac{M_{1}}{\sqrt{3}},M_{1},0)}
  \MOOJointRow{\{E\mathbin{\Vert} C_{3}^{+}\}}{(0,2 n_{x},n_{z})}{0}{0}{(0,0,0)}{(\frac{-2 M_{1}}{\sqrt{3}},0,0)}
  \MOOJointRow{\{E\mathbin{\Vert} C_{3}^{-}\}}{(-\sqrt{3} n_{x},-n_{x},n_{z})}{0}{0}{(0,0,0)}{(\frac{M_{1}}{\sqrt{3}},-M_{1},0)}
  \MOOJointRow{\{E\mathbin{\Vert} C_{23}^{''}\}}{(\sqrt{3} n_{x},-n_{x},-n_{z})}{0}{0}{(0,0,0)}{(-\frac{M_{1}}{\sqrt{3}},-M_{1},0)}
  \MOOJointRow{\{E\mathbin{\Vert} C_{2y}\}}{(-\sqrt{3} n_{x},-n_{x},-n_{z})}{0}{0}{(0,0,0)}{(-\frac{M_{1}}{\sqrt{3}},M_{1},0)}
  \MOOJointRow{\{E\mathbin{\Vert} C_{22}^{''}\}}{(0,2 n_{x},-n_{z})}{0}{0}{(0,0,0)}{(\frac{2 M_{1}}{\sqrt{3}},0,0)}
  \MOOJointRow{\{\Theta\mathbin{\Vert} C_{2z}\}}{(-\sqrt{3} n_{x},n_{x},n_{z})}{0}{0}{(0,0,0)}{(\frac{M_{1}}{\sqrt{3}},M_{1},0)}
  \MOOJointRow{\{\Theta\mathbin{\Vert} C_{6}^{-}\}}{(0,-2 n_{x},n_{z})}{0}{0}{(0,0,0)}{(\frac{-2 M_{1}}{\sqrt{3}},0,0)}
  \MOOJointRow{\{\Theta\mathbin{\Vert} C_{6}^{+}\}}{(\sqrt{3} n_{x},n_{x},n_{z})}{0}{0}{(0,0,0)}{(\frac{M_{1}}{\sqrt{3}},-M_{1},0)}
  \MOOJointRow{\{\Theta\mathbin{\Vert} C_{23}^{'}\}}{(-\sqrt{3} n_{x},n_{x},-n_{z})}{0}{0}{(0,0,0)}{(-\frac{M_{1}}{\sqrt{3}},-M_{1},0)}
  \MOOJointRow{\{\Theta\mathbin{\Vert} C_{2x}\}}{(\sqrt{3} n_{x},n_{x},-n_{z})}{0}{0}{(0,0,0)}{(-\frac{M_{1}}{\sqrt{3}},M_{1},0)}
  \MOOJointRow{\{\Theta\mathbin{\Vert} C_{22}^{'}\}}{(0,-2 n_{x},-n_{z})}{0}{0}{(0,0,0)}{(\frac{2 M_{1}}{\sqrt{3}},0,0)}
}
\MOOJointClass{24}{g}{\(G_{g}=\bigl\{\)\(\{E\mathbin{\Vert} E\}\),\allowbreak{} \(\{E\mathbin{\Vert} I\}\)\(\bigr\}\)}{
  \MOOJointRow{\{E\mathbin{\Vert} E\}}{(n_{x},n_{y},n_{z})}{0}{0}{(0,0,0)}{(M_{3},M_{2},M_{1})}
  \MOOJointRow{\{E\mathbin{\Vert} C_{3}^{+}\}}{(\frac{-n_{x}-\sqrt{3} n_{y}}{2},\frac{\sqrt{3} n_{x}-n_{y}}{2},n_{z})}{0}{0}{(0,0,0)}{(\frac{-\sqrt{3} M_{2}-M_{3}}{2},\frac{-M_{2}+\sqrt{3} M_{3}}{2},M_{1})}
  \MOOJointRow{\{E\mathbin{\Vert} C_{3}^{-}\}}{(\frac{-n_{x}+\sqrt{3} n_{y}}{2},\frac{-\sqrt{3} n_{x}-n_{y}}{2},n_{z})}{0}{0}{(0,0,0)}{(\frac{\sqrt{3} M_{2}-M_{3}}{2},\frac{-M_{2}-\sqrt{3} M_{3}}{2},M_{1})}
  \MOOJointRow{\{E\mathbin{\Vert} C_{23}^{''}\}}{(\frac{n_{x}-\sqrt{3} n_{y}}{2},\frac{-\sqrt{3} n_{x}-n_{y}}{2},-n_{z})}{0}{0}{(0,0,0)}{(\frac{-\sqrt{3} M_{2}+M_{3}}{2},\frac{-M_{2}-\sqrt{3} M_{3}}{2},-M_{1})}
  \MOOJointRow{\{E\mathbin{\Vert} C_{2y}\}}{(-n_{x},n_{y},-n_{z})}{0}{0}{(0,0,0)}{(-M_{3},M_{2},-M_{1})}
  \MOOJointRow{\{E\mathbin{\Vert} C_{22}^{''}\}}{(\frac{n_{x}+\sqrt{3} n_{y}}{2},\frac{\sqrt{3} n_{x}-n_{y}}{2},-n_{z})}{0}{0}{(0,0,0)}{(\frac{\sqrt{3} M_{2}+M_{3}}{2},\frac{-M_{2}+\sqrt{3} M_{3}}{2},-M_{1})}
  \MOOJointRow{\{\Theta\mathbin{\Vert} C_{2z}\}}{(-n_{x},-n_{y},n_{z})}{0}{0}{(0,0,0)}{(M_{3},M_{2},-M_{1})}
  \MOOJointRow{\{\Theta\mathbin{\Vert} C_{6}^{-}\}}{(\frac{n_{x}+\sqrt{3} n_{y}}{2},\frac{-\sqrt{3} n_{x}+n_{y}}{2},n_{z})}{0}{0}{(0,0,0)}{(\frac{-\sqrt{3} M_{2}-M_{3}}{2},\frac{-M_{2}+\sqrt{3} M_{3}}{2},-M_{1})}
  \MOOJointRow{\{\Theta\mathbin{\Vert} C_{6}^{+}\}}{(\frac{n_{x}-\sqrt{3} n_{y}}{2},\frac{\sqrt{3} n_{x}+n_{y}}{2},n_{z})}{0}{0}{(0,0,0)}{(\frac{\sqrt{3} M_{2}-M_{3}}{2},\frac{-M_{2}-\sqrt{3} M_{3}}{2},-M_{1})}
  \MOOJointRow{\{\Theta\mathbin{\Vert} C_{23}^{'}\}}{(\frac{-n_{x}+\sqrt{3} n_{y}}{2},\frac{\sqrt{3} n_{x}+n_{y}}{2},-n_{z})}{0}{0}{(0,0,0)}{(\frac{-\sqrt{3} M_{2}+M_{3}}{2},\frac{-M_{2}-\sqrt{3} M_{3}}{2},M_{1})}
  \MOOJointRow{\{\Theta\mathbin{\Vert} C_{2x}\}}{(n_{x},-n_{y},-n_{z})}{0}{0}{(0,0,0)}{(-M_{3},M_{2},M_{1})}
  \MOOJointRow{\{\Theta\mathbin{\Vert} C_{22}^{'}\}}{(\frac{-n_{x}-\sqrt{3} n_{y}}{2},\frac{-\sqrt{3} n_{x}+n_{y}}{2},-n_{z})}{0}{0}{(0,0,0)}{(\frac{\sqrt{3} M_{2}+M_{3}}{2},\frac{-M_{2}+\sqrt{3} M_{3}}{2},M_{1})}
  \MOOJointRow{\{C_{2\perp}\Theta\mathbin{\Vert} E\}}{(-n_{x},-n_{y},-n_{z})}{0}{0}{(0,0,0)}{(-M_{3},-M_{2},-M_{1})}
  \MOOJointRow{\{C_{2\perp}\Theta\mathbin{\Vert} C_{3}^{+}\}}{(\frac{n_{x}+\sqrt{3} n_{y}}{2},\frac{-\sqrt{3} n_{x}+n_{y}}{2},-n_{z})}{0}{0}{(0,0,0)}{(\frac{\sqrt{3} M_{2}+M_{3}}{2},\frac{M_{2}-\sqrt{3} M_{3}}{2},-M_{1})}
  \MOOJointRow{\{C_{2\perp}\Theta\mathbin{\Vert} C_{3}^{-}\}}{(\frac{n_{x}-\sqrt{3} n_{y}}{2},\frac{\sqrt{3} n_{x}+n_{y}}{2},-n_{z})}{0}{0}{(0,0,0)}{(\frac{-\sqrt{3} M_{2}+M_{3}}{2},\frac{M_{2}+\sqrt{3} M_{3}}{2},-M_{1})}
  \MOOJointRow{\{C_{2\perp}\Theta\mathbin{\Vert} C_{23}^{''}\}}{(\frac{-n_{x}+\sqrt{3} n_{y}}{2},\frac{\sqrt{3} n_{x}+n_{y}}{2},n_{z})}{0}{0}{(0,0,0)}{(\frac{\sqrt{3} M_{2}-M_{3}}{2},\frac{M_{2}+\sqrt{3} M_{3}}{2},M_{1})}
  \MOOJointRow{\{C_{2\perp}\Theta\mathbin{\Vert} C_{2y}\}}{(n_{x},-n_{y},n_{z})}{0}{0}{(0,0,0)}{(M_{3},-M_{2},M_{1})}
  \MOOJointRow{\{C_{2\perp}\Theta\mathbin{\Vert} C_{22}^{''}\}}{(\frac{-n_{x}-\sqrt{3} n_{y}}{2},\frac{-\sqrt{3} n_{x}+n_{y}}{2},n_{z})}{0}{0}{(0,0,0)}{(\frac{-\sqrt{3} M_{2}-M_{3}}{2},\frac{M_{2}-\sqrt{3} M_{3}}{2},M_{1})}
  \MOOJointRow{\{C_{2\perp}\mathbin{\Vert} C_{2z}\}}{(n_{x},n_{y},-n_{z})}{0}{0}{(0,0,0)}{(-M_{3},-M_{2},M_{1})}
  \MOOJointRow{\{C_{2\perp}\mathbin{\Vert} C_{6}^{-}\}}{(\frac{-n_{x}-\sqrt{3} n_{y}}{2},\frac{\sqrt{3} n_{x}-n_{y}}{2},-n_{z})}{0}{0}{(0,0,0)}{(\frac{\sqrt{3} M_{2}+M_{3}}{2},\frac{M_{2}-\sqrt{3} M_{3}}{2},M_{1})}
  \MOOJointRow{\{C_{2\perp}\mathbin{\Vert} C_{6}^{+}\}}{(\frac{-n_{x}+\sqrt{3} n_{y}}{2},\frac{-\sqrt{3} n_{x}-n_{y}}{2},-n_{z})}{0}{0}{(0,0,0)}{(\frac{-\sqrt{3} M_{2}+M_{3}}{2},\frac{M_{2}+\sqrt{3} M_{3}}{2},M_{1})}
  \MOOJointRow{\{C_{2\perp}\mathbin{\Vert} C_{23}^{'}\}}{(\frac{n_{x}-\sqrt{3} n_{y}}{2},\frac{-\sqrt{3} n_{x}-n_{y}}{2},n_{z})}{0}{0}{(0,0,0)}{(\frac{\sqrt{3} M_{2}-M_{3}}{2},\frac{M_{2}+\sqrt{3} M_{3}}{2},-M_{1})}
  \MOOJointRow{\{C_{2\perp}\mathbin{\Vert} C_{2x}\}}{(-n_{x},n_{y},n_{z})}{0}{0}{(0,0,0)}{(M_{3},-M_{2},-M_{1})}
  \MOOJointRow{\{C_{2\perp}\mathbin{\Vert} C_{22}^{'}\}}{(\frac{n_{x}+\sqrt{3} n_{y}}{2},\frac{\sqrt{3} n_{x}-n_{y}}{2},n_{z})}{0}{0}{(0,0,0)}{(\frac{-\sqrt{3} M_{2}-M_{3}}{2},\frac{M_{2}-\sqrt{3} M_{3}}{2},-M_{1})}
}
\MOOJointEndTable

\MOOJointTable{Wyckoff MOOs and tensorial forms for \mbox{\texttt{191.1.2.7.L}}, \mbox{\texttt{192.1.2.7.L}}, \mbox{\texttt{193.1.2.7.L}}, \mbox{\texttt{194.1.2.7.L}}}{tab:magnetic-orientation-157,tab:moo-responses-157}
\MOOJointClass{2}{a}{\(G_{a}=\bigl\{\)\(\{E\mathbin{\Vert} E\}\),\allowbreak{} \(\{E\mathbin{\Vert} C_{3}^{+}\}\),\allowbreak{} \(\{E\mathbin{\Vert} C_{3}^{-}\}\),\allowbreak{} \(\{E\mathbin{\Vert} I\}\),\allowbreak{} \(\{E\mathbin{\Vert} S_{6}^{-}\}\),\allowbreak{} \(\{E\mathbin{\Vert} S_{6}^{+}\}\),\allowbreak{} \(\{\Theta\mathbin{\Vert} C_{2z}\}\),\allowbreak{} \(\{\Theta\mathbin{\Vert} C_{6}^{-}\}\),\allowbreak{} \(\{\Theta\mathbin{\Vert} C_{6}^{+}\}\),\allowbreak{} \(\{\Theta\mathbin{\Vert} \sigma_{z}\}\),\allowbreak{} \(\{\Theta\mathbin{\Vert} S_{3}^{+}\}\),\allowbreak{} \(\{\Theta\mathbin{\Vert} S_{3}^{-}\}\),\allowbreak{} \(\{C_{2\perp}\Theta\mathbin{\Vert} C_{23}^{'}\}\),\allowbreak{} \(\{C_{2\perp}\Theta\mathbin{\Vert} C_{2x}\}\),\allowbreak{} \(\{C_{2\perp}\Theta\mathbin{\Vert} C_{22}^{'}\}\),\allowbreak{} \(\{C_{2\perp}\Theta\mathbin{\Vert} \sigma_{d3}\}\),\allowbreak{} \(\{C_{2\perp}\Theta\mathbin{\Vert} \sigma_{x}\}\),\allowbreak{} \(\{C_{2\perp}\Theta\mathbin{\Vert} \sigma_{d2}\}\),\allowbreak{} \(\{C_{2\perp}\mathbin{\Vert} C_{23}^{''}\}\),\allowbreak{} \(\{C_{2\perp}\mathbin{\Vert} C_{2y}\}\),\allowbreak{} \(\{C_{2\perp}\mathbin{\Vert} C_{22}^{''}\}\),\allowbreak{} \(\{C_{2\perp}\mathbin{\Vert} \sigma_{v3}\}\),\allowbreak{} \(\{C_{2\perp}\mathbin{\Vert} \sigma_{y}\}\),\allowbreak{} \(\{C_{2\perp}\mathbin{\Vert} \sigma_{v2}\}\)\(\bigr\}\)}{
  \MOOJointRow{\{E\mathbin{\Vert} E\}}{(0,0,1)}{0}{0}{(0,0,0)}{(0,0,0)}
  \MOOJointRow{\{E\mathbin{\Vert} C_{23}^{'}\}}{(0,0,-1)}{0}{0}{(0,0,0)}{(0,0,0)}
}
\MOOJointClass{6}{b}{\(G_{b}=\bigl\{\)\(\{E\mathbin{\Vert} E\}\),\allowbreak{} \(\{E\mathbin{\Vert} C_{23}^{'}\}\),\allowbreak{} \(\{E\mathbin{\Vert} I\}\),\allowbreak{} \(\{E\mathbin{\Vert} \sigma_{d3}\}\),\allowbreak{} \(\{C_{2\perp}\mathbin{\Vert} C_{2z}\}\),\allowbreak{} \(\{C_{2\perp}\mathbin{\Vert} C_{23}^{''}\}\),\allowbreak{} \(\{C_{2\perp}\mathbin{\Vert} \sigma_{z}\}\),\allowbreak{} \(\{C_{2\perp}\mathbin{\Vert} \sigma_{v3}\}\)\(\bigr\}\)}{
  \MOOJointRow{\{E\mathbin{\Vert} E\}}{(1,\sqrt{3},0)}{0}{0}{(0,0,0)}{(0,0,0)}
  \MOOJointRow{\{E\mathbin{\Vert} C_{3}^{+}\}}{(-2,0,0)}{0}{0}{(0,0,0)}{(0,0,0)}
  \MOOJointRow{\{E\mathbin{\Vert} C_{3}^{-}\}}{(1,-\sqrt{3},0)}{0}{0}{(0,0,0)}{(0,0,0)}
  \MOOJointRow{\{\Theta\mathbin{\Vert} C_{2z}\}}{(-1,-\sqrt{3},0)}{0}{0}{(0,0,0)}{(0,0,0)}
  \MOOJointRow{\{\Theta\mathbin{\Vert} C_{6}^{-}\}}{(2,0,0)}{0}{0}{(0,0,0)}{(0,0,0)}
  \MOOJointRow{\{\Theta\mathbin{\Vert} C_{6}^{+}\}}{(-1,\sqrt{3},0)}{0}{0}{(0,0,0)}{(0,0,0)}
}
\MOOJointClass{6}{c}{\(G_{c}=\bigl\{\)\(\{E\mathbin{\Vert} E\}\),\allowbreak{} \(\{E\mathbin{\Vert} I\}\),\allowbreak{} \(\{\Theta\mathbin{\Vert} C_{23}^{''}\}\),\allowbreak{} \(\{\Theta\mathbin{\Vert} \sigma_{v3}\}\),\allowbreak{} \(\{C_{2\perp}\Theta\mathbin{\Vert} C_{23}^{'}\}\),\allowbreak{} \(\{C_{2\perp}\Theta\mathbin{\Vert} \sigma_{d3}\}\),\allowbreak{} \(\{C_{2\perp}\mathbin{\Vert} C_{2z}\}\),\allowbreak{} \(\{C_{2\perp}\mathbin{\Vert} \sigma_{z}\}\)\(\bigr\}\)}{
  \MOOJointRow{\{E\mathbin{\Vert} E\}}{(\sqrt{3},-1,0)}{0}{0}{(0,0,0)}{(0,0,M_{1})}
  \MOOJointRow{\{E\mathbin{\Vert} C_{3}^{+}\}}{(0,2,0)}{0}{0}{(0,0,0)}{(0,0,M_{1})}
  \MOOJointRow{\{E\mathbin{\Vert} C_{3}^{-}\}}{(-\sqrt{3},-1,0)}{0}{0}{(0,0,0)}{(0,0,M_{1})}
  \MOOJointRow{\{E\mathbin{\Vert} C_{23}^{'}\}}{(-\sqrt{3},1,0)}{0}{0}{(0,0,0)}{(0,0,-M_{1})}
  \MOOJointRow{\{E\mathbin{\Vert} C_{2x}\}}{(\sqrt{3},1,0)}{0}{0}{(0,0,0)}{(0,0,-M_{1})}
  \MOOJointRow{\{E\mathbin{\Vert} C_{22}^{'}\}}{(0,-2,0)}{0}{0}{(0,0,0)}{(0,0,-M_{1})}
}
\MOOJointClass{12}{d}{\(G_{d}=\bigl\{\)\(\{E\mathbin{\Vert} E\}\),\allowbreak{} \(\{E\mathbin{\Vert} I\}\),\allowbreak{} \(\{C_{2\perp}\mathbin{\Vert} C_{2z}\}\),\allowbreak{} \(\{C_{2\perp}\mathbin{\Vert} \sigma_{z}\}\)\(\bigr\}\)}{
  \MOOJointRow{\{E\mathbin{\Vert} E\}}{(n_{x},n_{y},0)}{0}{0}{(0,0,0)}{(0,0,M_{1})}
  \MOOJointRow{\{E\mathbin{\Vert} C_{3}^{+}\}}{(\frac{-n_{x}-\sqrt{3} n_{y}}{2},\frac{\sqrt{3} n_{x}-n_{y}}{2},0)}{0}{0}{(0,0,0)}{(0,0,M_{1})}
  \MOOJointRow{\{E\mathbin{\Vert} C_{3}^{-}\}}{(\frac{-n_{x}+\sqrt{3} n_{y}}{2},\frac{-\sqrt{3} n_{x}-n_{y}}{2},0)}{0}{0}{(0,0,0)}{(0,0,M_{1})}
  \MOOJointRow{\{E\mathbin{\Vert} C_{23}^{'}\}}{(\frac{-n_{x}+\sqrt{3} n_{y}}{2},\frac{\sqrt{3} n_{x}+n_{y}}{2},0)}{0}{0}{(0,0,0)}{(0,0,-M_{1})}
  \MOOJointRow{\{E\mathbin{\Vert} C_{2x}\}}{(n_{x},-n_{y},0)}{0}{0}{(0,0,0)}{(0,0,-M_{1})}
  \MOOJointRow{\{E\mathbin{\Vert} C_{22}^{'}\}}{(\frac{-n_{x}-\sqrt{3} n_{y}}{2},\frac{-\sqrt{3} n_{x}+n_{y}}{2},0)}{0}{0}{(0,0,0)}{(0,0,-M_{1})}
  \MOOJointRow{\{\Theta\mathbin{\Vert} C_{2z}\}}{(-n_{x},-n_{y},0)}{0}{0}{(0,0,0)}{(0,0,-M_{1})}
  \MOOJointRow{\{\Theta\mathbin{\Vert} C_{6}^{-}\}}{(\frac{n_{x}+\sqrt{3} n_{y}}{2},\frac{-\sqrt{3} n_{x}+n_{y}}{2},0)}{0}{0}{(0,0,0)}{(0,0,-M_{1})}
  \MOOJointRow{\{\Theta\mathbin{\Vert} C_{6}^{+}\}}{(\frac{n_{x}-\sqrt{3} n_{y}}{2},\frac{\sqrt{3} n_{x}+n_{y}}{2},0)}{0}{0}{(0,0,0)}{(0,0,-M_{1})}
  \MOOJointRow{\{\Theta\mathbin{\Vert} C_{23}^{''}\}}{(\frac{n_{x}-\sqrt{3} n_{y}}{2},\frac{-\sqrt{3} n_{x}-n_{y}}{2},0)}{0}{0}{(0,0,0)}{(0,0,M_{1})}
  \MOOJointRow{\{\Theta\mathbin{\Vert} C_{2y}\}}{(-n_{x},n_{y},0)}{0}{0}{(0,0,0)}{(0,0,M_{1})}
  \MOOJointRow{\{\Theta\mathbin{\Vert} C_{22}^{''}\}}{(\frac{n_{x}+\sqrt{3} n_{y}}{2},\frac{\sqrt{3} n_{x}-n_{y}}{2},0)}{0}{0}{(0,0,0)}{(0,0,M_{1})}
}
\MOOJointClass{12}{e}{\(G_{e}=\bigl\{\)\(\{E\mathbin{\Vert} E\}\),\allowbreak{} \(\{E\mathbin{\Vert} I\}\),\allowbreak{} \(\{C_{2\perp}\Theta\mathbin{\Vert} C_{23}^{'}\}\),\allowbreak{} \(\{C_{2\perp}\Theta\mathbin{\Vert} \sigma_{d3}\}\)\(\bigr\}\)}{
  \MOOJointRow{\{E\mathbin{\Vert} E\}}{(\sqrt{3} n_{x},-n_{x},n_{z})}{0}{0}{(0,0,0)}{(-\sqrt{3} M_{2},M_{2},M_{1})}
  \MOOJointRow{\{E\mathbin{\Vert} C_{3}^{+}\}}{(0,2 n_{x},n_{z})}{0}{0}{(0,0,0)}{(0,-2 M_{2},M_{1})}
  \MOOJointRow{\{E\mathbin{\Vert} C_{3}^{-}\}}{(-\sqrt{3} n_{x},-n_{x},n_{z})}{0}{0}{(0,0,0)}{(\sqrt{3} M_{2},M_{2},M_{1})}
  \MOOJointRow{\{E\mathbin{\Vert} C_{23}^{'}\}}{(-\sqrt{3} n_{x},n_{x},-n_{z})}{0}{0}{(0,0,0)}{(\sqrt{3} M_{2},-M_{2},-M_{1})}
  \MOOJointRow{\{E\mathbin{\Vert} C_{2x}\}}{(\sqrt{3} n_{x},n_{x},-n_{z})}{0}{0}{(0,0,0)}{(-\sqrt{3} M_{2},-M_{2},-M_{1})}
  \MOOJointRow{\{E\mathbin{\Vert} C_{22}^{'}\}}{(0,-2 n_{x},-n_{z})}{0}{0}{(0,0,0)}{(0,2 M_{2},-M_{1})}
  \MOOJointRow{\{\Theta\mathbin{\Vert} C_{2z}\}}{(-\sqrt{3} n_{x},n_{x},n_{z})}{0}{0}{(0,0,0)}{(-\sqrt{3} M_{2},M_{2},-M_{1})}
  \MOOJointRow{\{\Theta\mathbin{\Vert} C_{6}^{-}\}}{(0,-2 n_{x},n_{z})}{0}{0}{(0,0,0)}{(0,-2 M_{2},-M_{1})}
  \MOOJointRow{\{\Theta\mathbin{\Vert} C_{6}^{+}\}}{(\sqrt{3} n_{x},n_{x},n_{z})}{0}{0}{(0,0,0)}{(\sqrt{3} M_{2},M_{2},-M_{1})}
  \MOOJointRow{\{\Theta\mathbin{\Vert} C_{23}^{''}\}}{(\sqrt{3} n_{x},-n_{x},-n_{z})}{0}{0}{(0,0,0)}{(\sqrt{3} M_{2},-M_{2},M_{1})}
  \MOOJointRow{\{\Theta\mathbin{\Vert} C_{2y}\}}{(-\sqrt{3} n_{x},-n_{x},-n_{z})}{0}{0}{(0,0,0)}{(-\sqrt{3} M_{2},-M_{2},M_{1})}
  \MOOJointRow{\{\Theta\mathbin{\Vert} C_{22}^{''}\}}{(0,2 n_{x},-n_{z})}{0}{0}{(0,0,0)}{(0,2 M_{2},M_{1})}
}
\MOOJointClass{12}{f}{\(G_{f}=\bigl\{\)\(\{E\mathbin{\Vert} E\}\),\allowbreak{} \(\{E\mathbin{\Vert} I\}\),\allowbreak{} \(\{C_{2\perp}\mathbin{\Vert} C_{23}^{''}\}\),\allowbreak{} \(\{C_{2\perp}\mathbin{\Vert} \sigma_{v3}\}\)\(\bigr\}\)}{
  \MOOJointRow{\{E\mathbin{\Vert} E\}}{(n_{x},\sqrt{3} n_{x},n_{z})}{0}{0}{(0,0,0)}{(-\sqrt{3} M_{1},M_{1},0)}
  \MOOJointRow{\{E\mathbin{\Vert} C_{3}^{+}\}}{(-2 n_{x},0,n_{z})}{0}{0}{(0,0,0)}{(0,-2 M_{1},0)}
  \MOOJointRow{\{E\mathbin{\Vert} C_{3}^{-}\}}{(n_{x},-\sqrt{3} n_{x},n_{z})}{0}{0}{(0,0,0)}{(\sqrt{3} M_{1},M_{1},0)}
  \MOOJointRow{\{E\mathbin{\Vert} C_{23}^{'}\}}{(n_{x},\sqrt{3} n_{x},-n_{z})}{0}{0}{(0,0,0)}{(\sqrt{3} M_{1},-M_{1},0)}
  \MOOJointRow{\{E\mathbin{\Vert} C_{2x}\}}{(n_{x},-\sqrt{3} n_{x},-n_{z})}{0}{0}{(0,0,0)}{(-\sqrt{3} M_{1},-M_{1},0)}
  \MOOJointRow{\{E\mathbin{\Vert} C_{22}^{'}\}}{(-2 n_{x},0,-n_{z})}{0}{0}{(0,0,0)}{(0,2 M_{1},0)}
  \MOOJointRow{\{\Theta\mathbin{\Vert} C_{2z}\}}{(-n_{x},-\sqrt{3} n_{x},n_{z})}{0}{0}{(0,0,0)}{(-\sqrt{3} M_{1},M_{1},0)}
  \MOOJointRow{\{\Theta\mathbin{\Vert} C_{6}^{-}\}}{(2 n_{x},0,n_{z})}{0}{0}{(0,0,0)}{(0,-2 M_{1},0)}
  \MOOJointRow{\{\Theta\mathbin{\Vert} C_{6}^{+}\}}{(-n_{x},\sqrt{3} n_{x},n_{z})}{0}{0}{(0,0,0)}{(\sqrt{3} M_{1},M_{1},0)}
  \MOOJointRow{\{\Theta\mathbin{\Vert} C_{23}^{''}\}}{(-n_{x},-\sqrt{3} n_{x},-n_{z})}{0}{0}{(0,0,0)}{(\sqrt{3} M_{1},-M_{1},0)}
  \MOOJointRow{\{\Theta\mathbin{\Vert} C_{2y}\}}{(-n_{x},\sqrt{3} n_{x},-n_{z})}{0}{0}{(0,0,0)}{(-\sqrt{3} M_{1},-M_{1},0)}
  \MOOJointRow{\{\Theta\mathbin{\Vert} C_{22}^{''}\}}{(2 n_{x},0,-n_{z})}{0}{0}{(0,0,0)}{(0,2 M_{1},0)}
}
\MOOJointClass{24}{g}{\(G_{g}=\bigl\{\)\(\{E\mathbin{\Vert} E\}\),\allowbreak{} \(\{E\mathbin{\Vert} I\}\)\(\bigr\}\)}{
  \MOOJointRow{\{E\mathbin{\Vert} E\}}{(n_{x},n_{y},n_{z})}{0}{0}{(0,0,0)}{(M_{3},M_{2},M_{1})}
  \MOOJointRow{\{E\mathbin{\Vert} C_{3}^{+}\}}{(\frac{-n_{x}-\sqrt{3} n_{y}}{2},\frac{\sqrt{3} n_{x}-n_{y}}{2},n_{z})}{0}{0}{(0,0,0)}{(\frac{-\sqrt{3} M_{2}-M_{3}}{2},\frac{-M_{2}+\sqrt{3} M_{3}}{2},M_{1})}
  \MOOJointRow{\{E\mathbin{\Vert} C_{3}^{-}\}}{(\frac{-n_{x}+\sqrt{3} n_{y}}{2},\frac{-\sqrt{3} n_{x}-n_{y}}{2},n_{z})}{0}{0}{(0,0,0)}{(\frac{\sqrt{3} M_{2}-M_{3}}{2},\frac{-M_{2}-\sqrt{3} M_{3}}{2},M_{1})}
  \MOOJointRow{\{E\mathbin{\Vert} C_{23}^{'}\}}{(\frac{-n_{x}+\sqrt{3} n_{y}}{2},\frac{\sqrt{3} n_{x}+n_{y}}{2},-n_{z})}{0}{0}{(0,0,0)}{(\frac{\sqrt{3} M_{2}-M_{3}}{2},\frac{M_{2}+\sqrt{3} M_{3}}{2},-M_{1})}
  \MOOJointRow{\{E\mathbin{\Vert} C_{2x}\}}{(n_{x},-n_{y},-n_{z})}{0}{0}{(0,0,0)}{(M_{3},-M_{2},-M_{1})}
  \MOOJointRow{\{E\mathbin{\Vert} C_{22}^{'}\}}{(\frac{-n_{x}-\sqrt{3} n_{y}}{2},\frac{-\sqrt{3} n_{x}+n_{y}}{2},-n_{z})}{0}{0}{(0,0,0)}{(\frac{-\sqrt{3} M_{2}-M_{3}}{2},\frac{M_{2}-\sqrt{3} M_{3}}{2},-M_{1})}
  \MOOJointRow{\{\Theta\mathbin{\Vert} C_{2z}\}}{(-n_{x},-n_{y},n_{z})}{0}{0}{(0,0,0)}{(M_{3},M_{2},-M_{1})}
  \MOOJointRow{\{\Theta\mathbin{\Vert} C_{6}^{-}\}}{(\frac{n_{x}+\sqrt{3} n_{y}}{2},\frac{-\sqrt{3} n_{x}+n_{y}}{2},n_{z})}{0}{0}{(0,0,0)}{(\frac{-\sqrt{3} M_{2}-M_{3}}{2},\frac{-M_{2}+\sqrt{3} M_{3}}{2},-M_{1})}
  \MOOJointRow{\{\Theta\mathbin{\Vert} C_{6}^{+}\}}{(\frac{n_{x}-\sqrt{3} n_{y}}{2},\frac{\sqrt{3} n_{x}+n_{y}}{2},n_{z})}{0}{0}{(0,0,0)}{(\frac{\sqrt{3} M_{2}-M_{3}}{2},\frac{-M_{2}-\sqrt{3} M_{3}}{2},-M_{1})}
  \MOOJointRow{\{\Theta\mathbin{\Vert} C_{23}^{''}\}}{(\frac{n_{x}-\sqrt{3} n_{y}}{2},\frac{-\sqrt{3} n_{x}-n_{y}}{2},-n_{z})}{0}{0}{(0,0,0)}{(\frac{\sqrt{3} M_{2}-M_{3}}{2},\frac{M_{2}+\sqrt{3} M_{3}}{2},M_{1})}
  \MOOJointRow{\{\Theta\mathbin{\Vert} C_{2y}\}}{(-n_{x},n_{y},-n_{z})}{0}{0}{(0,0,0)}{(M_{3},-M_{2},M_{1})}
  \MOOJointRow{\{\Theta\mathbin{\Vert} C_{22}^{''}\}}{(\frac{n_{x}+\sqrt{3} n_{y}}{2},\frac{\sqrt{3} n_{x}-n_{y}}{2},-n_{z})}{0}{0}{(0,0,0)}{(\frac{-\sqrt{3} M_{2}-M_{3}}{2},\frac{M_{2}-\sqrt{3} M_{3}}{2},M_{1})}
  \MOOJointRow{\{C_{2\perp}\Theta\mathbin{\Vert} E\}}{(-n_{x},-n_{y},-n_{z})}{0}{0}{(0,0,0)}{(-M_{3},-M_{2},-M_{1})}
  \MOOJointRow{\{C_{2\perp}\Theta\mathbin{\Vert} C_{3}^{+}\}}{(\frac{n_{x}+\sqrt{3} n_{y}}{2},\frac{-\sqrt{3} n_{x}+n_{y}}{2},-n_{z})}{0}{0}{(0,0,0)}{(\frac{\sqrt{3} M_{2}+M_{3}}{2},\frac{M_{2}-\sqrt{3} M_{3}}{2},-M_{1})}
  \MOOJointRow{\{C_{2\perp}\Theta\mathbin{\Vert} C_{3}^{-}\}}{(\frac{n_{x}-\sqrt{3} n_{y}}{2},\frac{\sqrt{3} n_{x}+n_{y}}{2},-n_{z})}{0}{0}{(0,0,0)}{(\frac{-\sqrt{3} M_{2}+M_{3}}{2},\frac{M_{2}+\sqrt{3} M_{3}}{2},-M_{1})}
  \MOOJointRow{\{C_{2\perp}\Theta\mathbin{\Vert} C_{23}^{'}\}}{(\frac{n_{x}-\sqrt{3} n_{y}}{2},\frac{-\sqrt{3} n_{x}-n_{y}}{2},n_{z})}{0}{0}{(0,0,0)}{(\frac{-\sqrt{3} M_{2}+M_{3}}{2},\frac{-M_{2}-\sqrt{3} M_{3}}{2},M_{1})}
  \MOOJointRow{\{C_{2\perp}\Theta\mathbin{\Vert} C_{2x}\}}{(-n_{x},n_{y},n_{z})}{0}{0}{(0,0,0)}{(-M_{3},M_{2},M_{1})}
  \MOOJointRow{\{C_{2\perp}\Theta\mathbin{\Vert} C_{22}^{'}\}}{(\frac{n_{x}+\sqrt{3} n_{y}}{2},\frac{\sqrt{3} n_{x}-n_{y}}{2},n_{z})}{0}{0}{(0,0,0)}{(\frac{\sqrt{3} M_{2}+M_{3}}{2},\frac{-M_{2}+\sqrt{3} M_{3}}{2},M_{1})}
  \MOOJointRow{\{C_{2\perp}\mathbin{\Vert} C_{2z}\}}{(n_{x},n_{y},-n_{z})}{0}{0}{(0,0,0)}{(-M_{3},-M_{2},M_{1})}
  \MOOJointRow{\{C_{2\perp}\mathbin{\Vert} C_{6}^{-}\}}{(\frac{-n_{x}-\sqrt{3} n_{y}}{2},\frac{\sqrt{3} n_{x}-n_{y}}{2},-n_{z})}{0}{0}{(0,0,0)}{(\frac{\sqrt{3} M_{2}+M_{3}}{2},\frac{M_{2}-\sqrt{3} M_{3}}{2},M_{1})}
  \MOOJointRow{\{C_{2\perp}\mathbin{\Vert} C_{6}^{+}\}}{(\frac{-n_{x}+\sqrt{3} n_{y}}{2},\frac{-\sqrt{3} n_{x}-n_{y}}{2},-n_{z})}{0}{0}{(0,0,0)}{(\frac{-\sqrt{3} M_{2}+M_{3}}{2},\frac{M_{2}+\sqrt{3} M_{3}}{2},M_{1})}
  \MOOJointRow{\{C_{2\perp}\mathbin{\Vert} C_{23}^{''}\}}{(\frac{-n_{x}+\sqrt{3} n_{y}}{2},\frac{\sqrt{3} n_{x}+n_{y}}{2},n_{z})}{0}{0}{(0,0,0)}{(\frac{-\sqrt{3} M_{2}+M_{3}}{2},\frac{-M_{2}-\sqrt{3} M_{3}}{2},-M_{1})}
  \MOOJointRow{\{C_{2\perp}\mathbin{\Vert} C_{2y}\}}{(n_{x},-n_{y},n_{z})}{0}{0}{(0,0,0)}{(-M_{3},M_{2},-M_{1})}
  \MOOJointRow{\{C_{2\perp}\mathbin{\Vert} C_{22}^{''}\}}{(\frac{-n_{x}-\sqrt{3} n_{y}}{2},\frac{-\sqrt{3} n_{x}+n_{y}}{2},n_{z})}{0}{0}{(0,0,0)}{(\frac{\sqrt{3} M_{2}+M_{3}}{2},\frac{-M_{2}+\sqrt{3} M_{3}}{2},-M_{1})}
}
\MOOJointEndTable

\MOOJointTable{Wyckoff MOOs and tensorial forms for \mbox{\texttt{191.2.1.1.L}}, \mbox{\texttt{191.2.1.2.L}}, \mbox{\texttt{191.2.1.3.L}}, \mbox{\texttt{191.2.1.4.L}}}{tab:magnetic-orientation-158,tab:moo-responses-158}
\MOOJointClass{2}{a}{\(G_{a}=\bigl\{\)\(\{E\mathbin{\Vert} E\}\),\allowbreak{} \(\{E\mathbin{\Vert} C_{3}^{+}\}\),\allowbreak{} \(\{E\mathbin{\Vert} C_{3}^{-}\}\),\allowbreak{} \(\{E\mathbin{\Vert} C_{2z}\}\),\allowbreak{} \(\{E\mathbin{\Vert} C_{6}^{-}\}\),\allowbreak{} \(\{E\mathbin{\Vert} C_{6}^{+}\}\),\allowbreak{} \(\{E\mathbin{\Vert} I\}\),\allowbreak{} \(\{E\mathbin{\Vert} S_{6}^{-}\}\),\allowbreak{} \(\{E\mathbin{\Vert} S_{6}^{+}\}\),\allowbreak{} \(\{E\mathbin{\Vert} \sigma_{z}\}\),\allowbreak{} \(\{E\mathbin{\Vert} S_{3}^{+}\}\),\allowbreak{} \(\{E\mathbin{\Vert} S_{3}^{-}\}\),\allowbreak{} \(\{\Theta\mathbin{\Vert} E\}\),\allowbreak{} \(\{\Theta\mathbin{\Vert} C_{3}^{+}\}\),\allowbreak{} \(\{\Theta\mathbin{\Vert} C_{3}^{-}\}\),\allowbreak{} \(\{\Theta\mathbin{\Vert} C_{2z}\}\),\allowbreak{} \(\{\Theta\mathbin{\Vert} C_{6}^{-}\}\),\allowbreak{} \(\{\Theta\mathbin{\Vert} C_{6}^{+}\}\),\allowbreak{} \(\{\Theta\mathbin{\Vert} I\}\),\allowbreak{} \(\{\Theta\mathbin{\Vert} S_{6}^{-}\}\),\allowbreak{} \(\{\Theta\mathbin{\Vert} S_{6}^{+}\}\),\allowbreak{} \(\{\Theta\mathbin{\Vert} \sigma_{z}\}\),\allowbreak{} \(\{\Theta\mathbin{\Vert} S_{3}^{+}\}\),\allowbreak{} \(\{\Theta\mathbin{\Vert} S_{3}^{-}\}\),\allowbreak{} \(\{C_{2\perp}\Theta\mathbin{\Vert} C_{23}^{''}\}\),\allowbreak{} \(\{C_{2\perp}\Theta\mathbin{\Vert} C_{2y}\}\),\allowbreak{} \(\{C_{2\perp}\Theta\mathbin{\Vert} C_{22}^{''}\}\),\allowbreak{} \(\{C_{2\perp}\Theta\mathbin{\Vert} C_{23}^{'}\}\),\allowbreak{} \(\{C_{2\perp}\Theta\mathbin{\Vert} C_{2x}\}\),\allowbreak{} \(\{C_{2\perp}\Theta\mathbin{\Vert} C_{22}^{'}\}\),\allowbreak{} \(\{C_{2\perp}\Theta\mathbin{\Vert} \sigma_{v3}\}\),\allowbreak{} \(\{C_{2\perp}\Theta\mathbin{\Vert} \sigma_{y}\}\),\allowbreak{} \(\{C_{2\perp}\Theta\mathbin{\Vert} \sigma_{v2}\}\),\allowbreak{} \(\{C_{2\perp}\Theta\mathbin{\Vert} \sigma_{d3}\}\),\allowbreak{} \(\{C_{2\perp}\Theta\mathbin{\Vert} \sigma_{x}\}\),\allowbreak{} \(\{C_{2\perp}\Theta\mathbin{\Vert} \sigma_{d2}\}\),\allowbreak{} \(\{C_{2\perp}\mathbin{\Vert} C_{23}^{''}\}\),\allowbreak{} \(\{C_{2\perp}\mathbin{\Vert} C_{2y}\}\),\allowbreak{} \(\{C_{2\perp}\mathbin{\Vert} C_{22}^{''}\}\),\allowbreak{} \(\{C_{2\perp}\mathbin{\Vert} C_{23}^{'}\}\),\allowbreak{} \(\{C_{2\perp}\mathbin{\Vert} C_{2x}\}\),\allowbreak{} \(\{C_{2\perp}\mathbin{\Vert} C_{22}^{'}\}\),\allowbreak{} \(\{C_{2\perp}\mathbin{\Vert} \sigma_{v3}\}\),\allowbreak{} \(\{C_{2\perp}\mathbin{\Vert} \sigma_{y}\}\),\allowbreak{} \(\{C_{2\perp}\mathbin{\Vert} \sigma_{v2}\}\),\allowbreak{} \(\{C_{2\perp}\mathbin{\Vert} \sigma_{d3}\}\),\allowbreak{} \(\{C_{2\perp}\mathbin{\Vert} \sigma_{x}\}\),\allowbreak{} \(\{C_{2\perp}\mathbin{\Vert} \sigma_{d2}\}\)\(\bigr\}\)}{
  \MOOJointRow{\{E\mathbin{\Vert} E\}}{(0,0,1)}{0}{0}{(0,0,0)}{(0,0,0)}
  \MOOJointRow{\{E\mathbin{\Vert} C_{23}^{''}\}}{(0,0,-1)}{0}{0}{(0,0,0)}{(0,0,0)}
}
\MOOJointClass{6}{b}{\(G_{b}=\bigl\{\)\(\{E\mathbin{\Vert} E\}\),\allowbreak{} \(\{E\mathbin{\Vert} C_{23}^{''}\}\),\allowbreak{} \(\{E\mathbin{\Vert} I\}\),\allowbreak{} \(\{E\mathbin{\Vert} \sigma_{v3}\}\),\allowbreak{} \(\{\Theta\mathbin{\Vert} E\}\),\allowbreak{} \(\{\Theta\mathbin{\Vert} C_{23}^{''}\}\),\allowbreak{} \(\{\Theta\mathbin{\Vert} I\}\),\allowbreak{} \(\{\Theta\mathbin{\Vert} \sigma_{v3}\}\),\allowbreak{} \(\{C_{2\perp}\Theta\mathbin{\Vert} C_{2z}\}\),\allowbreak{} \(\{C_{2\perp}\Theta\mathbin{\Vert} C_{23}^{'}\}\),\allowbreak{} \(\{C_{2\perp}\Theta\mathbin{\Vert} \sigma_{z}\}\),\allowbreak{} \(\{C_{2\perp}\Theta\mathbin{\Vert} \sigma_{d3}\}\),\allowbreak{} \(\{C_{2\perp}\mathbin{\Vert} C_{2z}\}\),\allowbreak{} \(\{C_{2\perp}\mathbin{\Vert} C_{23}^{'}\}\),\allowbreak{} \(\{C_{2\perp}\mathbin{\Vert} \sigma_{z}\}\),\allowbreak{} \(\{C_{2\perp}\mathbin{\Vert} \sigma_{d3}\}\)\(\bigr\}\)}{
  \MOOJointRow{\{E\mathbin{\Vert} E\}}{(\sqrt{3},-1,0)}{0}{0}{(0,0,0)}{(0,0,0)}
  \MOOJointRow{\{E\mathbin{\Vert} C_{3}^{+}\}}{(0,2,0)}{0}{0}{(0,0,0)}{(0,0,0)}
  \MOOJointRow{\{E\mathbin{\Vert} C_{3}^{-}\}}{(-\sqrt{3},-1,0)}{0}{0}{(0,0,0)}{(0,0,0)}
  \MOOJointRow{\{E\mathbin{\Vert} C_{2z}\}}{(-\sqrt{3},1,0)}{0}{0}{(0,0,0)}{(0,0,0)}
  \MOOJointRow{\{E\mathbin{\Vert} C_{6}^{-}\}}{(0,-2,0)}{0}{0}{(0,0,0)}{(0,0,0)}
  \MOOJointRow{\{E\mathbin{\Vert} C_{6}^{+}\}}{(\sqrt{3},1,0)}{0}{0}{(0,0,0)}{(0,0,0)}
}
\MOOJointClass{6}{c}{\(G_{c}=\bigl\{\)\(\{E\mathbin{\Vert} E\}\),\allowbreak{} \(\{E\mathbin{\Vert} C_{23}^{'}\}\),\allowbreak{} \(\{E\mathbin{\Vert} I\}\),\allowbreak{} \(\{E\mathbin{\Vert} \sigma_{d3}\}\),\allowbreak{} \(\{\Theta\mathbin{\Vert} E\}\),\allowbreak{} \(\{\Theta\mathbin{\Vert} C_{23}^{'}\}\),\allowbreak{} \(\{\Theta\mathbin{\Vert} I\}\),\allowbreak{} \(\{\Theta\mathbin{\Vert} \sigma_{d3}\}\),\allowbreak{} \(\{C_{2\perp}\Theta\mathbin{\Vert} C_{2z}\}\),\allowbreak{} \(\{C_{2\perp}\Theta\mathbin{\Vert} C_{23}^{''}\}\),\allowbreak{} \(\{C_{2\perp}\Theta\mathbin{\Vert} \sigma_{z}\}\),\allowbreak{} \(\{C_{2\perp}\Theta\mathbin{\Vert} \sigma_{v3}\}\),\allowbreak{} \(\{C_{2\perp}\mathbin{\Vert} C_{2z}\}\),\allowbreak{} \(\{C_{2\perp}\mathbin{\Vert} C_{23}^{''}\}\),\allowbreak{} \(\{C_{2\perp}\mathbin{\Vert} \sigma_{z}\}\),\allowbreak{} \(\{C_{2\perp}\mathbin{\Vert} \sigma_{v3}\}\)\(\bigr\}\)}{
  \MOOJointRow{\{E\mathbin{\Vert} E\}}{(1,\sqrt{3},0)}{0}{0}{(0,0,0)}{(0,0,0)}
  \MOOJointRow{\{E\mathbin{\Vert} C_{3}^{+}\}}{(-2,0,0)}{0}{0}{(0,0,0)}{(0,0,0)}
  \MOOJointRow{\{E\mathbin{\Vert} C_{3}^{-}\}}{(1,-\sqrt{3},0)}{0}{0}{(0,0,0)}{(0,0,0)}
  \MOOJointRow{\{E\mathbin{\Vert} C_{2z}\}}{(-1,-\sqrt{3},0)}{0}{0}{(0,0,0)}{(0,0,0)}
  \MOOJointRow{\{E\mathbin{\Vert} C_{6}^{-}\}}{(2,0,0)}{0}{0}{(0,0,0)}{(0,0,0)}
  \MOOJointRow{\{E\mathbin{\Vert} C_{6}^{+}\}}{(-1,\sqrt{3},0)}{0}{0}{(0,0,0)}{(0,0,0)}
}
\MOOJointClass{12}{d}{\(G_{d}=\bigl\{\)\(\{E\mathbin{\Vert} E\}\),\allowbreak{} \(\{E\mathbin{\Vert} I\}\),\allowbreak{} \(\{\Theta\mathbin{\Vert} E\}\),\allowbreak{} \(\{\Theta\mathbin{\Vert} I\}\),\allowbreak{} \(\{C_{2\perp}\Theta\mathbin{\Vert} C_{2z}\}\),\allowbreak{} \(\{C_{2\perp}\Theta\mathbin{\Vert} \sigma_{z}\}\),\allowbreak{} \(\{C_{2\perp}\mathbin{\Vert} C_{2z}\}\),\allowbreak{} \(\{C_{2\perp}\mathbin{\Vert} \sigma_{z}\}\)\(\bigr\}\)}{
  \MOOJointRow{\{E\mathbin{\Vert} E\}}{(n_{x},n_{y},0)}{0}{0}{(0,0,0)}{(0,0,0)}
  \MOOJointRow{\{E\mathbin{\Vert} C_{3}^{+}\}}{(\frac{-n_{x}-\sqrt{3} n_{y}}{2},\frac{\sqrt{3} n_{x}-n_{y}}{2},0)}{0}{0}{(0,0,0)}{(0,0,0)}
  \MOOJointRow{\{E\mathbin{\Vert} C_{3}^{-}\}}{(\frac{-n_{x}+\sqrt{3} n_{y}}{2},\frac{-\sqrt{3} n_{x}-n_{y}}{2},0)}{0}{0}{(0,0,0)}{(0,0,0)}
  \MOOJointRow{\{E\mathbin{\Vert} C_{2z}\}}{(-n_{x},-n_{y},0)}{0}{0}{(0,0,0)}{(0,0,0)}
  \MOOJointRow{\{E\mathbin{\Vert} C_{6}^{-}\}}{(\frac{n_{x}+\sqrt{3} n_{y}}{2},\frac{-\sqrt{3} n_{x}+n_{y}}{2},0)}{0}{0}{(0,0,0)}{(0,0,0)}
  \MOOJointRow{\{E\mathbin{\Vert} C_{6}^{+}\}}{(\frac{n_{x}-\sqrt{3} n_{y}}{2},\frac{\sqrt{3} n_{x}+n_{y}}{2},0)}{0}{0}{(0,0,0)}{(0,0,0)}
  \MOOJointRow{\{E\mathbin{\Vert} C_{23}^{''}\}}{(\frac{n_{x}-\sqrt{3} n_{y}}{2},\frac{-\sqrt{3} n_{x}-n_{y}}{2},0)}{0}{0}{(0,0,0)}{(0,0,0)}
  \MOOJointRow{\{E\mathbin{\Vert} C_{2y}\}}{(-n_{x},n_{y},0)}{0}{0}{(0,0,0)}{(0,0,0)}
  \MOOJointRow{\{E\mathbin{\Vert} C_{22}^{''}\}}{(\frac{n_{x}+\sqrt{3} n_{y}}{2},\frac{\sqrt{3} n_{x}-n_{y}}{2},0)}{0}{0}{(0,0,0)}{(0,0,0)}
  \MOOJointRow{\{E\mathbin{\Vert} C_{23}^{'}\}}{(\frac{-n_{x}+\sqrt{3} n_{y}}{2},\frac{\sqrt{3} n_{x}+n_{y}}{2},0)}{0}{0}{(0,0,0)}{(0,0,0)}
  \MOOJointRow{\{E\mathbin{\Vert} C_{2x}\}}{(n_{x},-n_{y},0)}{0}{0}{(0,0,0)}{(0,0,0)}
  \MOOJointRow{\{E\mathbin{\Vert} C_{22}^{'}\}}{(\frac{-n_{x}-\sqrt{3} n_{y}}{2},\frac{-\sqrt{3} n_{x}+n_{y}}{2},0)}{0}{0}{(0,0,0)}{(0,0,0)}
}
\MOOJointClass{12}{e}{\(G_{e}=\bigl\{\)\(\{E\mathbin{\Vert} E\}\),\allowbreak{} \(\{E\mathbin{\Vert} I\}\),\allowbreak{} \(\{\Theta\mathbin{\Vert} E\}\),\allowbreak{} \(\{\Theta\mathbin{\Vert} I\}\),\allowbreak{} \(\{C_{2\perp}\Theta\mathbin{\Vert} C_{23}^{''}\}\),\allowbreak{} \(\{C_{2\perp}\Theta\mathbin{\Vert} \sigma_{v3}\}\),\allowbreak{} \(\{C_{2\perp}\mathbin{\Vert} C_{23}^{''}\}\),\allowbreak{} \(\{C_{2\perp}\mathbin{\Vert} \sigma_{v3}\}\)\(\bigr\}\)}{
  \MOOJointRow{\{E\mathbin{\Vert} E\}}{(n_{x},\sqrt{3} n_{x},n_{z})}{0}{0}{(0,0,0)}{(0,0,0)}
  \MOOJointRow{\{E\mathbin{\Vert} C_{3}^{+}\}}{(-2 n_{x},0,n_{z})}{0}{0}{(0,0,0)}{(0,0,0)}
  \MOOJointRow{\{E\mathbin{\Vert} C_{3}^{-}\}}{(n_{x},-\sqrt{3} n_{x},n_{z})}{0}{0}{(0,0,0)}{(0,0,0)}
  \MOOJointRow{\{E\mathbin{\Vert} C_{2z}\}}{(-n_{x},-\sqrt{3} n_{x},n_{z})}{0}{0}{(0,0,0)}{(0,0,0)}
  \MOOJointRow{\{E\mathbin{\Vert} C_{6}^{-}\}}{(2 n_{x},0,n_{z})}{0}{0}{(0,0,0)}{(0,0,0)}
  \MOOJointRow{\{E\mathbin{\Vert} C_{6}^{+}\}}{(-n_{x},\sqrt{3} n_{x},n_{z})}{0}{0}{(0,0,0)}{(0,0,0)}
  \MOOJointRow{\{E\mathbin{\Vert} C_{23}^{''}\}}{(-n_{x},-\sqrt{3} n_{x},-n_{z})}{0}{0}{(0,0,0)}{(0,0,0)}
  \MOOJointRow{\{E\mathbin{\Vert} C_{2y}\}}{(-n_{x},\sqrt{3} n_{x},-n_{z})}{0}{0}{(0,0,0)}{(0,0,0)}
  \MOOJointRow{\{E\mathbin{\Vert} C_{22}^{''}\}}{(2 n_{x},0,-n_{z})}{0}{0}{(0,0,0)}{(0,0,0)}
  \MOOJointRow{\{E\mathbin{\Vert} C_{23}^{'}\}}{(n_{x},\sqrt{3} n_{x},-n_{z})}{0}{0}{(0,0,0)}{(0,0,0)}
  \MOOJointRow{\{E\mathbin{\Vert} C_{2x}\}}{(n_{x},-\sqrt{3} n_{x},-n_{z})}{0}{0}{(0,0,0)}{(0,0,0)}
  \MOOJointRow{\{E\mathbin{\Vert} C_{22}^{'}\}}{(-2 n_{x},0,-n_{z})}{0}{0}{(0,0,0)}{(0,0,0)}
}
\MOOJointClass{12}{f}{\(G_{f}=\bigl\{\)\(\{E\mathbin{\Vert} E\}\),\allowbreak{} \(\{E\mathbin{\Vert} I\}\),\allowbreak{} \(\{\Theta\mathbin{\Vert} E\}\),\allowbreak{} \(\{\Theta\mathbin{\Vert} I\}\),\allowbreak{} \(\{C_{2\perp}\Theta\mathbin{\Vert} C_{23}^{'}\}\),\allowbreak{} \(\{C_{2\perp}\Theta\mathbin{\Vert} \sigma_{d3}\}\),\allowbreak{} \(\{C_{2\perp}\mathbin{\Vert} C_{23}^{'}\}\),\allowbreak{} \(\{C_{2\perp}\mathbin{\Vert} \sigma_{d3}\}\)\(\bigr\}\)}{
  \MOOJointRow{\{E\mathbin{\Vert} E\}}{(\sqrt{3} n_{x},-n_{x},n_{z})}{0}{0}{(0,0,0)}{(0,0,0)}
  \MOOJointRow{\{E\mathbin{\Vert} C_{3}^{+}\}}{(0,2 n_{x},n_{z})}{0}{0}{(0,0,0)}{(0,0,0)}
  \MOOJointRow{\{E\mathbin{\Vert} C_{3}^{-}\}}{(-\sqrt{3} n_{x},-n_{x},n_{z})}{0}{0}{(0,0,0)}{(0,0,0)}
  \MOOJointRow{\{E\mathbin{\Vert} C_{2z}\}}{(-\sqrt{3} n_{x},n_{x},n_{z})}{0}{0}{(0,0,0)}{(0,0,0)}
  \MOOJointRow{\{E\mathbin{\Vert} C_{6}^{-}\}}{(0,-2 n_{x},n_{z})}{0}{0}{(0,0,0)}{(0,0,0)}
  \MOOJointRow{\{E\mathbin{\Vert} C_{6}^{+}\}}{(\sqrt{3} n_{x},n_{x},n_{z})}{0}{0}{(0,0,0)}{(0,0,0)}
  \MOOJointRow{\{E\mathbin{\Vert} C_{23}^{''}\}}{(\sqrt{3} n_{x},-n_{x},-n_{z})}{0}{0}{(0,0,0)}{(0,0,0)}
  \MOOJointRow{\{E\mathbin{\Vert} C_{2y}\}}{(-\sqrt{3} n_{x},-n_{x},-n_{z})}{0}{0}{(0,0,0)}{(0,0,0)}
  \MOOJointRow{\{E\mathbin{\Vert} C_{22}^{''}\}}{(0,2 n_{x},-n_{z})}{0}{0}{(0,0,0)}{(0,0,0)}
  \MOOJointRow{\{E\mathbin{\Vert} C_{23}^{'}\}}{(-\sqrt{3} n_{x},n_{x},-n_{z})}{0}{0}{(0,0,0)}{(0,0,0)}
  \MOOJointRow{\{E\mathbin{\Vert} C_{2x}\}}{(\sqrt{3} n_{x},n_{x},-n_{z})}{0}{0}{(0,0,0)}{(0,0,0)}
  \MOOJointRow{\{E\mathbin{\Vert} C_{22}^{'}\}}{(0,-2 n_{x},-n_{z})}{0}{0}{(0,0,0)}{(0,0,0)}
}
\MOOJointClass{24}{g}{\(G_{g}=\bigl\{\)\(\{E\mathbin{\Vert} E\}\),\allowbreak{} \(\{E\mathbin{\Vert} I\}\),\allowbreak{} \(\{\Theta\mathbin{\Vert} E\}\),\allowbreak{} \(\{\Theta\mathbin{\Vert} I\}\)\(\bigr\}\)}{
  \MOOJointRow{\{E\mathbin{\Vert} E\}}{(n_{x},n_{y},n_{z})}{0}{0}{(0,0,0)}{(0,0,0)}
  \MOOJointRow{\{E\mathbin{\Vert} C_{3}^{+}\}}{(\frac{-n_{x}-\sqrt{3} n_{y}}{2},\frac{\sqrt{3} n_{x}-n_{y}}{2},n_{z})}{0}{0}{(0,0,0)}{(0,0,0)}
  \MOOJointRow{\{E\mathbin{\Vert} C_{3}^{-}\}}{(\frac{-n_{x}+\sqrt{3} n_{y}}{2},\frac{-\sqrt{3} n_{x}-n_{y}}{2},n_{z})}{0}{0}{(0,0,0)}{(0,0,0)}
  \MOOJointRow{\{E\mathbin{\Vert} C_{2z}\}}{(-n_{x},-n_{y},n_{z})}{0}{0}{(0,0,0)}{(0,0,0)}
  \MOOJointRow{\{E\mathbin{\Vert} C_{6}^{-}\}}{(\frac{n_{x}+\sqrt{3} n_{y}}{2},\frac{-\sqrt{3} n_{x}+n_{y}}{2},n_{z})}{0}{0}{(0,0,0)}{(0,0,0)}
  \MOOJointRow{\{E\mathbin{\Vert} C_{6}^{+}\}}{(\frac{n_{x}-\sqrt{3} n_{y}}{2},\frac{\sqrt{3} n_{x}+n_{y}}{2},n_{z})}{0}{0}{(0,0,0)}{(0,0,0)}
  \MOOJointRow{\{E\mathbin{\Vert} C_{23}^{''}\}}{(\frac{n_{x}-\sqrt{3} n_{y}}{2},\frac{-\sqrt{3} n_{x}-n_{y}}{2},-n_{z})}{0}{0}{(0,0,0)}{(0,0,0)}
  \MOOJointRow{\{E\mathbin{\Vert} C_{2y}\}}{(-n_{x},n_{y},-n_{z})}{0}{0}{(0,0,0)}{(0,0,0)}
  \MOOJointRow{\{E\mathbin{\Vert} C_{22}^{''}\}}{(\frac{n_{x}+\sqrt{3} n_{y}}{2},\frac{\sqrt{3} n_{x}-n_{y}}{2},-n_{z})}{0}{0}{(0,0,0)}{(0,0,0)}
  \MOOJointRow{\{E\mathbin{\Vert} C_{23}^{'}\}}{(\frac{-n_{x}+\sqrt{3} n_{y}}{2},\frac{\sqrt{3} n_{x}+n_{y}}{2},-n_{z})}{0}{0}{(0,0,0)}{(0,0,0)}
  \MOOJointRow{\{E\mathbin{\Vert} C_{2x}\}}{(n_{x},-n_{y},-n_{z})}{0}{0}{(0,0,0)}{(0,0,0)}
  \MOOJointRow{\{E\mathbin{\Vert} C_{22}^{'}\}}{(\frac{-n_{x}-\sqrt{3} n_{y}}{2},\frac{-\sqrt{3} n_{x}+n_{y}}{2},-n_{z})}{0}{0}{(0,0,0)}{(0,0,0)}
  \MOOJointRow{\{C_{2\perp}\Theta\mathbin{\Vert} E\}}{(-n_{x},-n_{y},-n_{z})}{0}{0}{(0,0,0)}{(0,0,0)}
  \MOOJointRow{\{C_{2\perp}\Theta\mathbin{\Vert} C_{3}^{+}\}}{(\frac{n_{x}+\sqrt{3} n_{y}}{2},\frac{-\sqrt{3} n_{x}+n_{y}}{2},-n_{z})}{0}{0}{(0,0,0)}{(0,0,0)}
  \MOOJointRow{\{C_{2\perp}\Theta\mathbin{\Vert} C_{3}^{-}\}}{(\frac{n_{x}-\sqrt{3} n_{y}}{2},\frac{\sqrt{3} n_{x}+n_{y}}{2},-n_{z})}{0}{0}{(0,0,0)}{(0,0,0)}
  \MOOJointRow{\{C_{2\perp}\Theta\mathbin{\Vert} C_{2z}\}}{(n_{x},n_{y},-n_{z})}{0}{0}{(0,0,0)}{(0,0,0)}
  \MOOJointRow{\{C_{2\perp}\Theta\mathbin{\Vert} C_{6}^{-}\}}{(\frac{-n_{x}-\sqrt{3} n_{y}}{2},\frac{\sqrt{3} n_{x}-n_{y}}{2},-n_{z})}{0}{0}{(0,0,0)}{(0,0,0)}
  \MOOJointRow{\{C_{2\perp}\Theta\mathbin{\Vert} C_{6}^{+}\}}{(\frac{-n_{x}+\sqrt{3} n_{y}}{2},\frac{-\sqrt{3} n_{x}-n_{y}}{2},-n_{z})}{0}{0}{(0,0,0)}{(0,0,0)}
  \MOOJointRow{\{C_{2\perp}\Theta\mathbin{\Vert} C_{23}^{''}\}}{(\frac{-n_{x}+\sqrt{3} n_{y}}{2},\frac{\sqrt{3} n_{x}+n_{y}}{2},n_{z})}{0}{0}{(0,0,0)}{(0,0,0)}
  \MOOJointRow{\{C_{2\perp}\Theta\mathbin{\Vert} C_{2y}\}}{(n_{x},-n_{y},n_{z})}{0}{0}{(0,0,0)}{(0,0,0)}
  \MOOJointRow{\{C_{2\perp}\Theta\mathbin{\Vert} C_{22}^{''}\}}{(\frac{-n_{x}-\sqrt{3} n_{y}}{2},\frac{-\sqrt{3} n_{x}+n_{y}}{2},n_{z})}{0}{0}{(0,0,0)}{(0,0,0)}
  \MOOJointRow{\{C_{2\perp}\Theta\mathbin{\Vert} C_{23}^{'}\}}{(\frac{n_{x}-\sqrt{3} n_{y}}{2},\frac{-\sqrt{3} n_{x}-n_{y}}{2},n_{z})}{0}{0}{(0,0,0)}{(0,0,0)}
  \MOOJointRow{\{C_{2\perp}\Theta\mathbin{\Vert} C_{2x}\}}{(-n_{x},n_{y},n_{z})}{0}{0}{(0,0,0)}{(0,0,0)}
  \MOOJointRow{\{C_{2\perp}\Theta\mathbin{\Vert} C_{22}^{'}\}}{(\frac{n_{x}+\sqrt{3} n_{y}}{2},\frac{\sqrt{3} n_{x}-n_{y}}{2},n_{z})}{0}{0}{(0,0,0)}{(0,0,0)}
}
\MOOJointEndTable

\MOOJointTable{Wyckoff MOOs and tensorial forms for \mbox{\texttt{195.1.1.1.L}}, \mbox{\texttt{196.1.1.1.L}}, \mbox{\texttt{197.1.1.1.L}}, \mbox{\texttt{198.1.1.1.L}}, \mbox{\texttt{199.1.1.1.L}}}{tab:magnetic-orientation-159,tab:moo-responses-159}
\MOOJointClass{6}{a}{\(G_{a}=\bigl\{\)\(\{E\mathbin{\Vert} E\}\),\allowbreak{} \(\{E\mathbin{\Vert} C_{2x}\}\),\allowbreak{} \(\{C_{2\perp}\Theta\mathbin{\Vert} C_{2z}\}\),\allowbreak{} \(\{C_{2\perp}\Theta\mathbin{\Vert} C_{2y}\}\)\(\bigr\}\)}{
  \MOOJointRow{\{E\mathbin{\Vert} E\}}{(1,0,0)}{A}{0}{(0,0,0)}{(M_{1},0,0)}
  \MOOJointRow{\{E\mathbin{\Vert} C_{2z}\}}{(-1,0,0)}{A}{0}{(0,0,0)}{(-M_{1},0,0)}
  \MOOJointRow{\{E\mathbin{\Vert} C_{31}^{+}\}}{(0,1,0)}{A}{0}{(0,0,0)}{(0,M_{1},0)}
  \MOOJointRow{\{E\mathbin{\Vert} C_{34}^{+}\}}{(0,-1,0)}{A}{0}{(0,0,0)}{(0,-M_{1},0)}
  \MOOJointRow{\{E\mathbin{\Vert} C_{31}^{-}\}}{(0,0,1)}{A}{0}{(0,0,0)}{(0,0,M_{1})}
  \MOOJointRow{\{E\mathbin{\Vert} C_{33}^{-}\}}{(0,0,-1)}{A}{0}{(0,0,0)}{(0,0,-M_{1})}
}
\MOOJointClass{8}{b}{\(G_{b}=\bigl\{\)\(\{E\mathbin{\Vert} E\}\),\allowbreak{} \(\{E\mathbin{\Vert} C_{33}^{+}\}\),\allowbreak{} \(\{E\mathbin{\Vert} C_{33}^{-}\}\)\(\bigr\}\)}{
  \MOOJointRow{\{E\mathbin{\Vert} E\}}{(-1,1,1)}{A}{B}{(-P_{1},P_{1},P_{1})}{(-M_{1},M_{1},M_{1})}
  \MOOJointRow{\{E\mathbin{\Vert} C_{2z}\}}{(1,-1,1)}{A}{B}{(P_{1},-P_{1},P_{1})}{(M_{1},-M_{1},M_{1})}
  \MOOJointRow{\{E\mathbin{\Vert} C_{2y}\}}{(1,1,-1)}{A}{B}{(P_{1},P_{1},-P_{1})}{(M_{1},M_{1},-M_{1})}
  \MOOJointRow{\{E\mathbin{\Vert} C_{2x}\}}{(-1,-1,-1)}{A}{B}{(-P_{1},-P_{1},-P_{1})}{(-M_{1},-M_{1},-M_{1})}
  \MOOJointRow{\{C_{2\perp}\Theta\mathbin{\Vert} E\}}{(1,-1,-1)}{A}{-B}{(-P_{1},P_{1},P_{1})}{(M_{1},-M_{1},-M_{1})}
  \MOOJointRow{\{C_{2\perp}\Theta\mathbin{\Vert} C_{2z}\}}{(-1,1,-1)}{A}{-B}{(P_{1},-P_{1},P_{1})}{(-M_{1},M_{1},-M_{1})}
  \MOOJointRow{\{C_{2\perp}\Theta\mathbin{\Vert} C_{2y}\}}{(-1,-1,1)}{A}{-B}{(P_{1},P_{1},-P_{1})}{(-M_{1},-M_{1},M_{1})}
  \MOOJointRow{\{C_{2\perp}\Theta\mathbin{\Vert} C_{2x}\}}{(1,1,1)}{A}{-B}{(-P_{1},-P_{1},-P_{1})}{(M_{1},M_{1},M_{1})}
}
\MOOJointClass{12}{c}{\(G_{c}=\bigl\{\)\(\{E\mathbin{\Vert} E\}\),\allowbreak{} \(\{C_{2\perp}\Theta\mathbin{\Vert} C_{2x}\}\)\(\bigr\}\)}{
  \MOOJointRow{\{E\mathbin{\Vert} E\}}{(0,n_{y},n_{z})}{A}{0}{(P_{1},0,0)}{(0,M_{2},M_{1})}
  \MOOJointRow{\{E\mathbin{\Vert} C_{2z}\}}{(0,-n_{y},n_{z})}{A}{0}{(-P_{1},0,0)}{(0,-M_{2},M_{1})}
  \MOOJointRow{\{E\mathbin{\Vert} C_{2y}\}}{(0,n_{y},-n_{z})}{A}{0}{(-P_{1},0,0)}{(0,M_{2},-M_{1})}
  \MOOJointRow{\{E\mathbin{\Vert} C_{2x}\}}{(0,-n_{y},-n_{z})}{A}{0}{(P_{1},0,0)}{(0,-M_{2},-M_{1})}
  \MOOJointRow{\{E\mathbin{\Vert} C_{31}^{+}\}}{(n_{z},0,n_{y})}{A}{0}{(0,P_{1},0)}{(M_{1},0,M_{2})}
  \MOOJointRow{\{E\mathbin{\Vert} C_{34}^{+}\}}{(n_{z},0,-n_{y})}{A}{0}{(0,-P_{1},0)}{(M_{1},0,-M_{2})}
  \MOOJointRow{\{E\mathbin{\Vert} C_{33}^{+}\}}{(-n_{z},0,n_{y})}{A}{0}{(0,-P_{1},0)}{(-M_{1},0,M_{2})}
  \MOOJointRow{\{E\mathbin{\Vert} C_{32}^{+}\}}{(-n_{z},0,-n_{y})}{A}{0}{(0,P_{1},0)}{(-M_{1},0,-M_{2})}
  \MOOJointRow{\{E\mathbin{\Vert} C_{31}^{-}\}}{(n_{y},n_{z},0)}{A}{0}{(0,0,P_{1})}{(M_{2},M_{1},0)}
  \MOOJointRow{\{E\mathbin{\Vert} C_{33}^{-}\}}{(-n_{y},n_{z},0)}{A}{0}{(0,0,-P_{1})}{(-M_{2},M_{1},0)}
  \MOOJointRow{\{E\mathbin{\Vert} C_{32}^{-}\}}{(n_{y},-n_{z},0)}{A}{0}{(0,0,-P_{1})}{(M_{2},-M_{1},0)}
  \MOOJointRow{\{E\mathbin{\Vert} C_{34}^{-}\}}{(-n_{y},-n_{z},0)}{A}{0}{(0,0,P_{1})}{(-M_{2},-M_{1},0)}
}
\MOOJointClass{24}{d}{\(G_{d}=\bigl\{\)\(\{E\mathbin{\Vert} E\}\)\(\bigr\}\)}{
  \MOOJointRow{\{E\mathbin{\Vert} E\}}{(n_{x},n_{y},n_{z})}{A}{B}{(P_{3},P_{2},P_{1})}{(M_{3},M_{2},M_{1})}
  \MOOJointRow{\{E\mathbin{\Vert} C_{2z}\}}{(-n_{x},-n_{y},n_{z})}{A}{B}{(-P_{3},-P_{2},P_{1})}{(-M_{3},-M_{2},M_{1})}
  \MOOJointRow{\{E\mathbin{\Vert} C_{2y}\}}{(-n_{x},n_{y},-n_{z})}{A}{B}{(-P_{3},P_{2},-P_{1})}{(-M_{3},M_{2},-M_{1})}
  \MOOJointRow{\{E\mathbin{\Vert} C_{2x}\}}{(n_{x},-n_{y},-n_{z})}{A}{B}{(P_{3},-P_{2},-P_{1})}{(M_{3},-M_{2},-M_{1})}
  \MOOJointRow{\{E\mathbin{\Vert} C_{31}^{+}\}}{(n_{z},n_{x},n_{y})}{A}{B}{(P_{1},P_{3},P_{2})}{(M_{1},M_{3},M_{2})}
  \MOOJointRow{\{E\mathbin{\Vert} C_{34}^{+}\}}{(n_{z},-n_{x},-n_{y})}{A}{B}{(P_{1},-P_{3},-P_{2})}{(M_{1},-M_{3},-M_{2})}
  \MOOJointRow{\{E\mathbin{\Vert} C_{33}^{+}\}}{(-n_{z},-n_{x},n_{y})}{A}{B}{(-P_{1},-P_{3},P_{2})}{(-M_{1},-M_{3},M_{2})}
  \MOOJointRow{\{E\mathbin{\Vert} C_{32}^{+}\}}{(-n_{z},n_{x},-n_{y})}{A}{B}{(-P_{1},P_{3},-P_{2})}{(-M_{1},M_{3},-M_{2})}
  \MOOJointRow{\{E\mathbin{\Vert} C_{31}^{-}\}}{(n_{y},n_{z},n_{x})}{A}{B}{(P_{2},P_{1},P_{3})}{(M_{2},M_{1},M_{3})}
  \MOOJointRow{\{E\mathbin{\Vert} C_{33}^{-}\}}{(-n_{y},n_{z},-n_{x})}{A}{B}{(-P_{2},P_{1},-P_{3})}{(-M_{2},M_{1},-M_{3})}
  \MOOJointRow{\{E\mathbin{\Vert} C_{32}^{-}\}}{(n_{y},-n_{z},-n_{x})}{A}{B}{(P_{2},-P_{1},-P_{3})}{(M_{2},-M_{1},-M_{3})}
  \MOOJointRow{\{E\mathbin{\Vert} C_{34}^{-}\}}{(-n_{y},-n_{z},n_{x})}{A}{B}{(-P_{2},-P_{1},P_{3})}{(-M_{2},-M_{1},M_{3})}
  \MOOJointRow{\{C_{2\perp}\Theta\mathbin{\Vert} E\}}{(-n_{x},-n_{y},-n_{z})}{A}{-B}{(P_{3},P_{2},P_{1})}{(-M_{3},-M_{2},-M_{1})}
  \MOOJointRow{\{C_{2\perp}\Theta\mathbin{\Vert} C_{2z}\}}{(n_{x},n_{y},-n_{z})}{A}{-B}{(-P_{3},-P_{2},P_{1})}{(M_{3},M_{2},-M_{1})}
  \MOOJointRow{\{C_{2\perp}\Theta\mathbin{\Vert} C_{2y}\}}{(n_{x},-n_{y},n_{z})}{A}{-B}{(-P_{3},P_{2},-P_{1})}{(M_{3},-M_{2},M_{1})}
  \MOOJointRow{\{C_{2\perp}\Theta\mathbin{\Vert} C_{2x}\}}{(-n_{x},n_{y},n_{z})}{A}{-B}{(P_{3},-P_{2},-P_{1})}{(-M_{3},M_{2},M_{1})}
  \MOOJointRow{\{C_{2\perp}\Theta\mathbin{\Vert} C_{31}^{+}\}}{(-n_{z},-n_{x},-n_{y})}{A}{-B}{(P_{1},P_{3},P_{2})}{(-M_{1},-M_{3},-M_{2})}
  \MOOJointRow{\{C_{2\perp}\Theta\mathbin{\Vert} C_{34}^{+}\}}{(-n_{z},n_{x},n_{y})}{A}{-B}{(P_{1},-P_{3},-P_{2})}{(-M_{1},M_{3},M_{2})}
  \MOOJointRow{\{C_{2\perp}\Theta\mathbin{\Vert} C_{33}^{+}\}}{(n_{z},n_{x},-n_{y})}{A}{-B}{(-P_{1},-P_{3},P_{2})}{(M_{1},M_{3},-M_{2})}
  \MOOJointRow{\{C_{2\perp}\Theta\mathbin{\Vert} C_{32}^{+}\}}{(n_{z},-n_{x},n_{y})}{A}{-B}{(-P_{1},P_{3},-P_{2})}{(M_{1},-M_{3},M_{2})}
  \MOOJointRow{\{C_{2\perp}\Theta\mathbin{\Vert} C_{31}^{-}\}}{(-n_{y},-n_{z},-n_{x})}{A}{-B}{(P_{2},P_{1},P_{3})}{(-M_{2},-M_{1},-M_{3})}
  \MOOJointRow{\{C_{2\perp}\Theta\mathbin{\Vert} C_{33}^{-}\}}{(n_{y},-n_{z},n_{x})}{A}{-B}{(-P_{2},P_{1},-P_{3})}{(M_{2},-M_{1},M_{3})}
  \MOOJointRow{\{C_{2\perp}\Theta\mathbin{\Vert} C_{32}^{-}\}}{(-n_{y},n_{z},n_{x})}{A}{-B}{(P_{2},-P_{1},-P_{3})}{(-M_{2},M_{1},M_{3})}
  \MOOJointRow{\{C_{2\perp}\Theta\mathbin{\Vert} C_{34}^{-}\}}{(n_{y},n_{z},-n_{x})}{A}{-B}{(-P_{2},-P_{1},P_{3})}{(M_{2},M_{1},-M_{3})}
}
\MOOJointEndTable

\MOOJointTable{Wyckoff MOOs and tensorial forms for \mbox{\texttt{195.2.1.1.L}}, \mbox{\texttt{197.2.1.1.L}}, \mbox{\texttt{199.2.1.1.L}}}{tab:magnetic-orientation-160,tab:moo-responses-160}
\MOOJointClass{6}{a}{\(G_{a}=\bigl\{\)\(\{E\mathbin{\Vert} E\}\),\allowbreak{} \(\{E\mathbin{\Vert} C_{2x}\}\),\allowbreak{} \(\{\Theta\mathbin{\Vert} E\}\),\allowbreak{} \(\{\Theta\mathbin{\Vert} C_{2x}\}\),\allowbreak{} \(\{C_{2\perp}\Theta\mathbin{\Vert} C_{2z}\}\),\allowbreak{} \(\{C_{2\perp}\Theta\mathbin{\Vert} C_{2y}\}\),\allowbreak{} \(\{C_{2\perp}\mathbin{\Vert} C_{2z}\}\),\allowbreak{} \(\{C_{2\perp}\mathbin{\Vert} C_{2y}\}\)\(\bigr\}\)}{
  \MOOJointRow{\{E\mathbin{\Vert} E\}}{(1,0,0)}{A}{0}{(0,0,0)}{(0,0,0)}
  \MOOJointRow{\{E\mathbin{\Vert} C_{2z}\}}{(-1,0,0)}{A}{0}{(0,0,0)}{(0,0,0)}
  \MOOJointRow{\{E\mathbin{\Vert} C_{31}^{+}\}}{(0,1,0)}{A}{0}{(0,0,0)}{(0,0,0)}
  \MOOJointRow{\{E\mathbin{\Vert} C_{34}^{+}\}}{(0,-1,0)}{A}{0}{(0,0,0)}{(0,0,0)}
  \MOOJointRow{\{E\mathbin{\Vert} C_{31}^{-}\}}{(0,0,1)}{A}{0}{(0,0,0)}{(0,0,0)}
  \MOOJointRow{\{E\mathbin{\Vert} C_{33}^{-}\}}{(0,0,-1)}{A}{0}{(0,0,0)}{(0,0,0)}
}
\MOOJointClass{8}{b}{\(G_{b}=\bigl\{\)\(\{E\mathbin{\Vert} E\}\),\allowbreak{} \(\{E\mathbin{\Vert} C_{33}^{+}\}\),\allowbreak{} \(\{E\mathbin{\Vert} C_{33}^{-}\}\),\allowbreak{} \(\{\Theta\mathbin{\Vert} E\}\),\allowbreak{} \(\{\Theta\mathbin{\Vert} C_{33}^{+}\}\),\allowbreak{} \(\{\Theta\mathbin{\Vert} C_{33}^{-}\}\)\(\bigr\}\)}{
  \MOOJointRow{\{E\mathbin{\Vert} E\}}{(-1,1,1)}{A}{0}{(-P_{1},P_{1},P_{1})}{(0,0,0)}
  \MOOJointRow{\{E\mathbin{\Vert} C_{2z}\}}{(1,-1,1)}{A}{0}{(P_{1},-P_{1},P_{1})}{(0,0,0)}
  \MOOJointRow{\{E\mathbin{\Vert} C_{2y}\}}{(1,1,-1)}{A}{0}{(P_{1},P_{1},-P_{1})}{(0,0,0)}
  \MOOJointRow{\{E\mathbin{\Vert} C_{2x}\}}{(-1,-1,-1)}{A}{0}{(-P_{1},-P_{1},-P_{1})}{(0,0,0)}
  \MOOJointRow{\{C_{2\perp}\Theta\mathbin{\Vert} E\}}{(1,-1,-1)}{A}{0}{(-P_{1},P_{1},P_{1})}{(0,0,0)}
  \MOOJointRow{\{C_{2\perp}\Theta\mathbin{\Vert} C_{2z}\}}{(-1,1,-1)}{A}{0}{(P_{1},-P_{1},P_{1})}{(0,0,0)}
  \MOOJointRow{\{C_{2\perp}\Theta\mathbin{\Vert} C_{2y}\}}{(-1,-1,1)}{A}{0}{(P_{1},P_{1},-P_{1})}{(0,0,0)}
  \MOOJointRow{\{C_{2\perp}\Theta\mathbin{\Vert} C_{2x}\}}{(1,1,1)}{A}{0}{(-P_{1},-P_{1},-P_{1})}{(0,0,0)}
}
\MOOJointClass{12}{c}{\(G_{c}=\bigl\{\)\(\{E\mathbin{\Vert} E\}\),\allowbreak{} \(\{\Theta\mathbin{\Vert} E\}\),\allowbreak{} \(\{C_{2\perp}\Theta\mathbin{\Vert} C_{2x}\}\),\allowbreak{} \(\{C_{2\perp}\mathbin{\Vert} C_{2x}\}\)\(\bigr\}\)}{
  \MOOJointRow{\{E\mathbin{\Vert} E\}}{(0,n_{y},n_{z})}{A}{0}{(P_{1},0,0)}{(0,0,0)}
  \MOOJointRow{\{E\mathbin{\Vert} C_{2z}\}}{(0,-n_{y},n_{z})}{A}{0}{(-P_{1},0,0)}{(0,0,0)}
  \MOOJointRow{\{E\mathbin{\Vert} C_{2y}\}}{(0,n_{y},-n_{z})}{A}{0}{(-P_{1},0,0)}{(0,0,0)}
  \MOOJointRow{\{E\mathbin{\Vert} C_{2x}\}}{(0,-n_{y},-n_{z})}{A}{0}{(P_{1},0,0)}{(0,0,0)}
  \MOOJointRow{\{E\mathbin{\Vert} C_{31}^{+}\}}{(n_{z},0,n_{y})}{A}{0}{(0,P_{1},0)}{(0,0,0)}
  \MOOJointRow{\{E\mathbin{\Vert} C_{34}^{+}\}}{(n_{z},0,-n_{y})}{A}{0}{(0,-P_{1},0)}{(0,0,0)}
  \MOOJointRow{\{E\mathbin{\Vert} C_{33}^{+}\}}{(-n_{z},0,n_{y})}{A}{0}{(0,-P_{1},0)}{(0,0,0)}
  \MOOJointRow{\{E\mathbin{\Vert} C_{32}^{+}\}}{(-n_{z},0,-n_{y})}{A}{0}{(0,P_{1},0)}{(0,0,0)}
  \MOOJointRow{\{E\mathbin{\Vert} C_{31}^{-}\}}{(n_{y},n_{z},0)}{A}{0}{(0,0,P_{1})}{(0,0,0)}
  \MOOJointRow{\{E\mathbin{\Vert} C_{33}^{-}\}}{(-n_{y},n_{z},0)}{A}{0}{(0,0,-P_{1})}{(0,0,0)}
  \MOOJointRow{\{E\mathbin{\Vert} C_{32}^{-}\}}{(n_{y},-n_{z},0)}{A}{0}{(0,0,-P_{1})}{(0,0,0)}
  \MOOJointRow{\{E\mathbin{\Vert} C_{34}^{-}\}}{(-n_{y},-n_{z},0)}{A}{0}{(0,0,P_{1})}{(0,0,0)}
}
\MOOJointClass{24}{d}{\(G_{d}=\bigl\{\)\(\{E\mathbin{\Vert} E\}\),\allowbreak{} \(\{\Theta\mathbin{\Vert} E\}\)\(\bigr\}\)}{
  \MOOJointRow{\{E\mathbin{\Vert} E\}}{(n_{x},n_{y},n_{z})}{A}{0}{(P_{3},P_{2},P_{1})}{(0,0,0)}
  \MOOJointRow{\{E\mathbin{\Vert} C_{2z}\}}{(-n_{x},-n_{y},n_{z})}{A}{0}{(-P_{3},-P_{2},P_{1})}{(0,0,0)}
  \MOOJointRow{\{E\mathbin{\Vert} C_{2y}\}}{(-n_{x},n_{y},-n_{z})}{A}{0}{(-P_{3},P_{2},-P_{1})}{(0,0,0)}
  \MOOJointRow{\{E\mathbin{\Vert} C_{2x}\}}{(n_{x},-n_{y},-n_{z})}{A}{0}{(P_{3},-P_{2},-P_{1})}{(0,0,0)}
  \MOOJointRow{\{E\mathbin{\Vert} C_{31}^{+}\}}{(n_{z},n_{x},n_{y})}{A}{0}{(P_{1},P_{3},P_{2})}{(0,0,0)}
  \MOOJointRow{\{E\mathbin{\Vert} C_{34}^{+}\}}{(n_{z},-n_{x},-n_{y})}{A}{0}{(P_{1},-P_{3},-P_{2})}{(0,0,0)}
  \MOOJointRow{\{E\mathbin{\Vert} C_{33}^{+}\}}{(-n_{z},-n_{x},n_{y})}{A}{0}{(-P_{1},-P_{3},P_{2})}{(0,0,0)}
  \MOOJointRow{\{E\mathbin{\Vert} C_{32}^{+}\}}{(-n_{z},n_{x},-n_{y})}{A}{0}{(-P_{1},P_{3},-P_{2})}{(0,0,0)}
  \MOOJointRow{\{E\mathbin{\Vert} C_{31}^{-}\}}{(n_{y},n_{z},n_{x})}{A}{0}{(P_{2},P_{1},P_{3})}{(0,0,0)}
  \MOOJointRow{\{E\mathbin{\Vert} C_{33}^{-}\}}{(-n_{y},n_{z},-n_{x})}{A}{0}{(-P_{2},P_{1},-P_{3})}{(0,0,0)}
  \MOOJointRow{\{E\mathbin{\Vert} C_{32}^{-}\}}{(n_{y},-n_{z},-n_{x})}{A}{0}{(P_{2},-P_{1},-P_{3})}{(0,0,0)}
  \MOOJointRow{\{E\mathbin{\Vert} C_{34}^{-}\}}{(-n_{y},-n_{z},n_{x})}{A}{0}{(-P_{2},-P_{1},P_{3})}{(0,0,0)}
  \MOOJointRow{\{C_{2\perp}\Theta\mathbin{\Vert} E\}}{(-n_{x},-n_{y},-n_{z})}{A}{0}{(P_{3},P_{2},P_{1})}{(0,0,0)}
  \MOOJointRow{\{C_{2\perp}\Theta\mathbin{\Vert} C_{2z}\}}{(n_{x},n_{y},-n_{z})}{A}{0}{(-P_{3},-P_{2},P_{1})}{(0,0,0)}
  \MOOJointRow{\{C_{2\perp}\Theta\mathbin{\Vert} C_{2y}\}}{(n_{x},-n_{y},n_{z})}{A}{0}{(-P_{3},P_{2},-P_{1})}{(0,0,0)}
  \MOOJointRow{\{C_{2\perp}\Theta\mathbin{\Vert} C_{2x}\}}{(-n_{x},n_{y},n_{z})}{A}{0}{(P_{3},-P_{2},-P_{1})}{(0,0,0)}
  \MOOJointRow{\{C_{2\perp}\Theta\mathbin{\Vert} C_{31}^{+}\}}{(-n_{z},-n_{x},-n_{y})}{A}{0}{(P_{1},P_{3},P_{2})}{(0,0,0)}
  \MOOJointRow{\{C_{2\perp}\Theta\mathbin{\Vert} C_{34}^{+}\}}{(-n_{z},n_{x},n_{y})}{A}{0}{(P_{1},-P_{3},-P_{2})}{(0,0,0)}
  \MOOJointRow{\{C_{2\perp}\Theta\mathbin{\Vert} C_{33}^{+}\}}{(n_{z},n_{x},-n_{y})}{A}{0}{(-P_{1},-P_{3},P_{2})}{(0,0,0)}
  \MOOJointRow{\{C_{2\perp}\Theta\mathbin{\Vert} C_{32}^{+}\}}{(n_{z},-n_{x},n_{y})}{A}{0}{(-P_{1},P_{3},-P_{2})}{(0,0,0)}
  \MOOJointRow{\{C_{2\perp}\Theta\mathbin{\Vert} C_{31}^{-}\}}{(-n_{y},-n_{z},-n_{x})}{A}{0}{(P_{2},P_{1},P_{3})}{(0,0,0)}
  \MOOJointRow{\{C_{2\perp}\Theta\mathbin{\Vert} C_{33}^{-}\}}{(n_{y},-n_{z},n_{x})}{A}{0}{(-P_{2},P_{1},-P_{3})}{(0,0,0)}
  \MOOJointRow{\{C_{2\perp}\Theta\mathbin{\Vert} C_{32}^{-}\}}{(-n_{y},n_{z},n_{x})}{A}{0}{(P_{2},-P_{1},-P_{3})}{(0,0,0)}
  \MOOJointRow{\{C_{2\perp}\Theta\mathbin{\Vert} C_{34}^{-}\}}{(n_{y},n_{z},-n_{x})}{A}{0}{(-P_{2},-P_{1},P_{3})}{(0,0,0)}
}
\MOOJointEndTable

\MOOJointTable{Wyckoff MOOs and tensorial forms for \mbox{\texttt{200.1.1.1.L}}, \mbox{\texttt{201.1.1.1.L}}, \mbox{\texttt{202.1.1.1.L}}, \mbox{\texttt{203.1.1.1.L}}, \mbox{\texttt{204.1.1.1.L}}, \mbox{\texttt{205.1.1.1.L}}, \mbox{\texttt{206.1.1.1.L}}}{tab:magnetic-orientation-161,tab:moo-responses-161}
\MOOJointClass{6}{a}{\(G_{a}=\bigl\{\)\(\{E\mathbin{\Vert} E\}\),\allowbreak{} \(\{E\mathbin{\Vert} C_{2x}\}\),\allowbreak{} \(\{E\mathbin{\Vert} I\}\),\allowbreak{} \(\{E\mathbin{\Vert} \sigma_{x}\}\),\allowbreak{} \(\{C_{2\perp}\Theta\mathbin{\Vert} C_{2z}\}\),\allowbreak{} \(\{C_{2\perp}\Theta\mathbin{\Vert} C_{2y}\}\),\allowbreak{} \(\{C_{2\perp}\Theta\mathbin{\Vert} \sigma_{z}\}\),\allowbreak{} \(\{C_{2\perp}\Theta\mathbin{\Vert} \sigma_{y}\}\)\(\bigr\}\)}{
  \MOOJointRow{\{E\mathbin{\Vert} E\}}{(1,0,0)}{0}{0}{(0,0,0)}{(M_{1},0,0)}
  \MOOJointRow{\{E\mathbin{\Vert} C_{2z}\}}{(-1,0,0)}{0}{0}{(0,0,0)}{(-M_{1},0,0)}
  \MOOJointRow{\{E\mathbin{\Vert} C_{31}^{+}\}}{(0,1,0)}{0}{0}{(0,0,0)}{(0,M_{1},0)}
  \MOOJointRow{\{E\mathbin{\Vert} C_{34}^{+}\}}{(0,-1,0)}{0}{0}{(0,0,0)}{(0,-M_{1},0)}
  \MOOJointRow{\{E\mathbin{\Vert} C_{31}^{-}\}}{(0,0,1)}{0}{0}{(0,0,0)}{(0,0,M_{1})}
  \MOOJointRow{\{E\mathbin{\Vert} C_{33}^{-}\}}{(0,0,-1)}{0}{0}{(0,0,0)}{(0,0,-M_{1})}
}
\MOOJointClass{8}{b}{\(G_{b}=\bigl\{\)\(\{E\mathbin{\Vert} E\}\),\allowbreak{} \(\{E\mathbin{\Vert} C_{33}^{+}\}\),\allowbreak{} \(\{E\mathbin{\Vert} C_{33}^{-}\}\),\allowbreak{} \(\{E\mathbin{\Vert} I\}\),\allowbreak{} \(\{E\mathbin{\Vert} S_{63}^{-}\}\),\allowbreak{} \(\{E\mathbin{\Vert} S_{63}^{+}\}\)\(\bigr\}\)}{
  \MOOJointRow{\{E\mathbin{\Vert} E\}}{(-1,1,1)}{0}{0}{(0,0,0)}{(-M_{1},M_{1},M_{1})}
  \MOOJointRow{\{E\mathbin{\Vert} C_{2z}\}}{(1,-1,1)}{0}{0}{(0,0,0)}{(M_{1},-M_{1},M_{1})}
  \MOOJointRow{\{E\mathbin{\Vert} C_{2y}\}}{(1,1,-1)}{0}{0}{(0,0,0)}{(M_{1},M_{1},-M_{1})}
  \MOOJointRow{\{E\mathbin{\Vert} C_{2x}\}}{(-1,-1,-1)}{0}{0}{(0,0,0)}{(-M_{1},-M_{1},-M_{1})}
  \MOOJointRow{\{C_{2\perp}\Theta\mathbin{\Vert} E\}}{(1,-1,-1)}{0}{0}{(0,0,0)}{(M_{1},-M_{1},-M_{1})}
  \MOOJointRow{\{C_{2\perp}\Theta\mathbin{\Vert} C_{2z}\}}{(-1,1,-1)}{0}{0}{(0,0,0)}{(-M_{1},M_{1},-M_{1})}
  \MOOJointRow{\{C_{2\perp}\Theta\mathbin{\Vert} C_{2y}\}}{(-1,-1,1)}{0}{0}{(0,0,0)}{(-M_{1},-M_{1},M_{1})}
  \MOOJointRow{\{C_{2\perp}\Theta\mathbin{\Vert} C_{2x}\}}{(1,1,1)}{0}{0}{(0,0,0)}{(M_{1},M_{1},M_{1})}
}
\MOOJointClass{12}{c}{\(G_{c}=\bigl\{\)\(\{E\mathbin{\Vert} E\}\),\allowbreak{} \(\{E\mathbin{\Vert} I\}\),\allowbreak{} \(\{C_{2\perp}\Theta\mathbin{\Vert} C_{2x}\}\),\allowbreak{} \(\{C_{2\perp}\Theta\mathbin{\Vert} \sigma_{x}\}\)\(\bigr\}\)}{
  \MOOJointRow{\{E\mathbin{\Vert} E\}}{(0,n_{y},n_{z})}{0}{0}{(0,0,0)}{(0,M_{2},M_{1})}
  \MOOJointRow{\{E\mathbin{\Vert} C_{2z}\}}{(0,-n_{y},n_{z})}{0}{0}{(0,0,0)}{(0,-M_{2},M_{1})}
  \MOOJointRow{\{E\mathbin{\Vert} C_{2y}\}}{(0,n_{y},-n_{z})}{0}{0}{(0,0,0)}{(0,M_{2},-M_{1})}
  \MOOJointRow{\{E\mathbin{\Vert} C_{2x}\}}{(0,-n_{y},-n_{z})}{0}{0}{(0,0,0)}{(0,-M_{2},-M_{1})}
  \MOOJointRow{\{E\mathbin{\Vert} C_{31}^{+}\}}{(n_{z},0,n_{y})}{0}{0}{(0,0,0)}{(M_{1},0,M_{2})}
  \MOOJointRow{\{E\mathbin{\Vert} C_{34}^{+}\}}{(n_{z},0,-n_{y})}{0}{0}{(0,0,0)}{(M_{1},0,-M_{2})}
  \MOOJointRow{\{E\mathbin{\Vert} C_{33}^{+}\}}{(-n_{z},0,n_{y})}{0}{0}{(0,0,0)}{(-M_{1},0,M_{2})}
  \MOOJointRow{\{E\mathbin{\Vert} C_{32}^{+}\}}{(-n_{z},0,-n_{y})}{0}{0}{(0,0,0)}{(-M_{1},0,-M_{2})}
  \MOOJointRow{\{E\mathbin{\Vert} C_{31}^{-}\}}{(n_{y},n_{z},0)}{0}{0}{(0,0,0)}{(M_{2},M_{1},0)}
  \MOOJointRow{\{E\mathbin{\Vert} C_{33}^{-}\}}{(-n_{y},n_{z},0)}{0}{0}{(0,0,0)}{(-M_{2},M_{1},0)}
  \MOOJointRow{\{E\mathbin{\Vert} C_{32}^{-}\}}{(n_{y},-n_{z},0)}{0}{0}{(0,0,0)}{(M_{2},-M_{1},0)}
  \MOOJointRow{\{E\mathbin{\Vert} C_{34}^{-}\}}{(-n_{y},-n_{z},0)}{0}{0}{(0,0,0)}{(-M_{2},-M_{1},0)}
}
\MOOJointClass{24}{d}{\(G_{d}=\bigl\{\)\(\{E\mathbin{\Vert} E\}\),\allowbreak{} \(\{E\mathbin{\Vert} I\}\)\(\bigr\}\)}{
  \MOOJointRow{\{E\mathbin{\Vert} E\}}{(n_{x},n_{y},n_{z})}{0}{0}{(0,0,0)}{(M_{3},M_{2},M_{1})}
  \MOOJointRow{\{E\mathbin{\Vert} C_{2z}\}}{(-n_{x},-n_{y},n_{z})}{0}{0}{(0,0,0)}{(-M_{3},-M_{2},M_{1})}
  \MOOJointRow{\{E\mathbin{\Vert} C_{2y}\}}{(-n_{x},n_{y},-n_{z})}{0}{0}{(0,0,0)}{(-M_{3},M_{2},-M_{1})}
  \MOOJointRow{\{E\mathbin{\Vert} C_{2x}\}}{(n_{x},-n_{y},-n_{z})}{0}{0}{(0,0,0)}{(M_{3},-M_{2},-M_{1})}
  \MOOJointRow{\{E\mathbin{\Vert} C_{31}^{+}\}}{(n_{z},n_{x},n_{y})}{0}{0}{(0,0,0)}{(M_{1},M_{3},M_{2})}
  \MOOJointRow{\{E\mathbin{\Vert} C_{34}^{+}\}}{(n_{z},-n_{x},-n_{y})}{0}{0}{(0,0,0)}{(M_{1},-M_{3},-M_{2})}
  \MOOJointRow{\{E\mathbin{\Vert} C_{33}^{+}\}}{(-n_{z},-n_{x},n_{y})}{0}{0}{(0,0,0)}{(-M_{1},-M_{3},M_{2})}
  \MOOJointRow{\{E\mathbin{\Vert} C_{32}^{+}\}}{(-n_{z},n_{x},-n_{y})}{0}{0}{(0,0,0)}{(-M_{1},M_{3},-M_{2})}
  \MOOJointRow{\{E\mathbin{\Vert} C_{31}^{-}\}}{(n_{y},n_{z},n_{x})}{0}{0}{(0,0,0)}{(M_{2},M_{1},M_{3})}
  \MOOJointRow{\{E\mathbin{\Vert} C_{33}^{-}\}}{(-n_{y},n_{z},-n_{x})}{0}{0}{(0,0,0)}{(-M_{2},M_{1},-M_{3})}
  \MOOJointRow{\{E\mathbin{\Vert} C_{32}^{-}\}}{(n_{y},-n_{z},-n_{x})}{0}{0}{(0,0,0)}{(M_{2},-M_{1},-M_{3})}
  \MOOJointRow{\{E\mathbin{\Vert} C_{34}^{-}\}}{(-n_{y},-n_{z},n_{x})}{0}{0}{(0,0,0)}{(-M_{2},-M_{1},M_{3})}
  \MOOJointRow{\{C_{2\perp}\Theta\mathbin{\Vert} E\}}{(-n_{x},-n_{y},-n_{z})}{0}{0}{(0,0,0)}{(-M_{3},-M_{2},-M_{1})}
  \MOOJointRow{\{C_{2\perp}\Theta\mathbin{\Vert} C_{2z}\}}{(n_{x},n_{y},-n_{z})}{0}{0}{(0,0,0)}{(M_{3},M_{2},-M_{1})}
  \MOOJointRow{\{C_{2\perp}\Theta\mathbin{\Vert} C_{2y}\}}{(n_{x},-n_{y},n_{z})}{0}{0}{(0,0,0)}{(M_{3},-M_{2},M_{1})}
  \MOOJointRow{\{C_{2\perp}\Theta\mathbin{\Vert} C_{2x}\}}{(-n_{x},n_{y},n_{z})}{0}{0}{(0,0,0)}{(-M_{3},M_{2},M_{1})}
  \MOOJointRow{\{C_{2\perp}\Theta\mathbin{\Vert} C_{31}^{+}\}}{(-n_{z},-n_{x},-n_{y})}{0}{0}{(0,0,0)}{(-M_{1},-M_{3},-M_{2})}
  \MOOJointRow{\{C_{2\perp}\Theta\mathbin{\Vert} C_{34}^{+}\}}{(-n_{z},n_{x},n_{y})}{0}{0}{(0,0,0)}{(-M_{1},M_{3},M_{2})}
  \MOOJointRow{\{C_{2\perp}\Theta\mathbin{\Vert} C_{33}^{+}\}}{(n_{z},n_{x},-n_{y})}{0}{0}{(0,0,0)}{(M_{1},M_{3},-M_{2})}
  \MOOJointRow{\{C_{2\perp}\Theta\mathbin{\Vert} C_{32}^{+}\}}{(n_{z},-n_{x},n_{y})}{0}{0}{(0,0,0)}{(M_{1},-M_{3},M_{2})}
  \MOOJointRow{\{C_{2\perp}\Theta\mathbin{\Vert} C_{31}^{-}\}}{(-n_{y},-n_{z},-n_{x})}{0}{0}{(0,0,0)}{(-M_{2},-M_{1},-M_{3})}
  \MOOJointRow{\{C_{2\perp}\Theta\mathbin{\Vert} C_{33}^{-}\}}{(n_{y},-n_{z},n_{x})}{0}{0}{(0,0,0)}{(M_{2},-M_{1},M_{3})}
  \MOOJointRow{\{C_{2\perp}\Theta\mathbin{\Vert} C_{32}^{-}\}}{(-n_{y},n_{z},n_{x})}{0}{0}{(0,0,0)}{(-M_{2},M_{1},M_{3})}
  \MOOJointRow{\{C_{2\perp}\Theta\mathbin{\Vert} C_{34}^{-}\}}{(n_{y},n_{z},-n_{x})}{0}{0}{(0,0,0)}{(M_{2},M_{1},-M_{3})}
}
\MOOJointEndTable

\MOOJointTable{Wyckoff MOOs and tensorial forms for \mbox{\texttt{200.1.2.1.L}}, \mbox{\texttt{201.1.2.1.L}}, \mbox{\texttt{202.1.2.1.L}}, \mbox{\texttt{203.1.2.1.L}}, \mbox{\texttt{204.1.2.1.L}}, \mbox{\texttt{205.1.2.1.L}}, \mbox{\texttt{206.1.2.1.L}}}{tab:magnetic-orientation-162,tab:moo-responses-162}
\MOOJointClass{6}{a}{\(G_{a}=\bigl\{\)\(\{E\mathbin{\Vert} E\}\),\allowbreak{} \(\{E\mathbin{\Vert} C_{2x}\}\),\allowbreak{} \(\{\Theta\mathbin{\Vert} I\}\),\allowbreak{} \(\{\Theta\mathbin{\Vert} \sigma_{x}\}\),\allowbreak{} \(\{C_{2\perp}\Theta\mathbin{\Vert} C_{2z}\}\),\allowbreak{} \(\{C_{2\perp}\Theta\mathbin{\Vert} C_{2y}\}\),\allowbreak{} \(\{C_{2\perp}\mathbin{\Vert} \sigma_{z}\}\),\allowbreak{} \(\{C_{2\perp}\mathbin{\Vert} \sigma_{y}\}\)\(\bigr\}\)}{
  \MOOJointRow{\{E\mathbin{\Vert} E\}}{(1,0,0)}{0}{0}{(0,0,0)}{(0,0,0)}
  \MOOJointRow{\{E\mathbin{\Vert} C_{2z}\}}{(-1,0,0)}{0}{0}{(0,0,0)}{(0,0,0)}
  \MOOJointRow{\{E\mathbin{\Vert} C_{31}^{+}\}}{(0,1,0)}{0}{0}{(0,0,0)}{(0,0,0)}
  \MOOJointRow{\{E\mathbin{\Vert} C_{34}^{+}\}}{(0,-1,0)}{0}{0}{(0,0,0)}{(0,0,0)}
  \MOOJointRow{\{E\mathbin{\Vert} C_{31}^{-}\}}{(0,0,1)}{0}{0}{(0,0,0)}{(0,0,0)}
  \MOOJointRow{\{E\mathbin{\Vert} C_{33}^{-}\}}{(0,0,-1)}{0}{0}{(0,0,0)}{(0,0,0)}
}
\MOOJointClass{8}{b}{\(G_{b}=\bigl\{\)\(\{E\mathbin{\Vert} E\}\),\allowbreak{} \(\{E\mathbin{\Vert} C_{33}^{+}\}\),\allowbreak{} \(\{E\mathbin{\Vert} C_{33}^{-}\}\),\allowbreak{} \(\{\Theta\mathbin{\Vert} I\}\),\allowbreak{} \(\{\Theta\mathbin{\Vert} S_{63}^{-}\}\),\allowbreak{} \(\{\Theta\mathbin{\Vert} S_{63}^{+}\}\)\(\bigr\}\)}{
  \MOOJointRow{\{E\mathbin{\Vert} E\}}{(-1,1,1)}{0}{B}{(0,0,0)}{(0,0,0)}
  \MOOJointRow{\{E\mathbin{\Vert} C_{2z}\}}{(1,-1,1)}{0}{B}{(0,0,0)}{(0,0,0)}
  \MOOJointRow{\{E\mathbin{\Vert} C_{2y}\}}{(1,1,-1)}{0}{B}{(0,0,0)}{(0,0,0)}
  \MOOJointRow{\{E\mathbin{\Vert} C_{2x}\}}{(-1,-1,-1)}{0}{B}{(0,0,0)}{(0,0,0)}
  \MOOJointRow{\{C_{2\perp}\Theta\mathbin{\Vert} E\}}{(1,-1,-1)}{0}{-B}{(0,0,0)}{(0,0,0)}
  \MOOJointRow{\{C_{2\perp}\Theta\mathbin{\Vert} C_{2z}\}}{(-1,1,-1)}{0}{-B}{(0,0,0)}{(0,0,0)}
  \MOOJointRow{\{C_{2\perp}\Theta\mathbin{\Vert} C_{2y}\}}{(-1,-1,1)}{0}{-B}{(0,0,0)}{(0,0,0)}
  \MOOJointRow{\{C_{2\perp}\Theta\mathbin{\Vert} C_{2x}\}}{(1,1,1)}{0}{-B}{(0,0,0)}{(0,0,0)}
}
\MOOJointClass{12}{c}{\(G_{c}=\bigl\{\)\(\{E\mathbin{\Vert} E\}\),\allowbreak{} \(\{\Theta\mathbin{\Vert} I\}\),\allowbreak{} \(\{C_{2\perp}\Theta\mathbin{\Vert} C_{2x}\}\),\allowbreak{} \(\{C_{2\perp}\mathbin{\Vert} \sigma_{x}\}\)\(\bigr\}\)}{
  \MOOJointRow{\{E\mathbin{\Vert} E\}}{(0,n_{y},n_{z})}{0}{0}{(0,0,0)}{(0,0,0)}
  \MOOJointRow{\{E\mathbin{\Vert} C_{2z}\}}{(0,-n_{y},n_{z})}{0}{0}{(0,0,0)}{(0,0,0)}
  \MOOJointRow{\{E\mathbin{\Vert} C_{2y}\}}{(0,n_{y},-n_{z})}{0}{0}{(0,0,0)}{(0,0,0)}
  \MOOJointRow{\{E\mathbin{\Vert} C_{2x}\}}{(0,-n_{y},-n_{z})}{0}{0}{(0,0,0)}{(0,0,0)}
  \MOOJointRow{\{E\mathbin{\Vert} C_{31}^{+}\}}{(n_{z},0,n_{y})}{0}{0}{(0,0,0)}{(0,0,0)}
  \MOOJointRow{\{E\mathbin{\Vert} C_{34}^{+}\}}{(n_{z},0,-n_{y})}{0}{0}{(0,0,0)}{(0,0,0)}
  \MOOJointRow{\{E\mathbin{\Vert} C_{33}^{+}\}}{(-n_{z},0,n_{y})}{0}{0}{(0,0,0)}{(0,0,0)}
  \MOOJointRow{\{E\mathbin{\Vert} C_{32}^{+}\}}{(-n_{z},0,-n_{y})}{0}{0}{(0,0,0)}{(0,0,0)}
  \MOOJointRow{\{E\mathbin{\Vert} C_{31}^{-}\}}{(n_{y},n_{z},0)}{0}{0}{(0,0,0)}{(0,0,0)}
  \MOOJointRow{\{E\mathbin{\Vert} C_{33}^{-}\}}{(-n_{y},n_{z},0)}{0}{0}{(0,0,0)}{(0,0,0)}
  \MOOJointRow{\{E\mathbin{\Vert} C_{32}^{-}\}}{(n_{y},-n_{z},0)}{0}{0}{(0,0,0)}{(0,0,0)}
  \MOOJointRow{\{E\mathbin{\Vert} C_{34}^{-}\}}{(-n_{y},-n_{z},0)}{0}{0}{(0,0,0)}{(0,0,0)}
}
\MOOJointClass{24}{d}{\(G_{d}=\bigl\{\)\(\{E\mathbin{\Vert} E\}\),\allowbreak{} \(\{\Theta\mathbin{\Vert} I\}\)\(\bigr\}\)}{
  \MOOJointRow{\{E\mathbin{\Vert} E\}}{(n_{x},n_{y},n_{z})}{0}{B}{(0,0,0)}{(0,0,0)}
  \MOOJointRow{\{E\mathbin{\Vert} C_{2z}\}}{(-n_{x},-n_{y},n_{z})}{0}{B}{(0,0,0)}{(0,0,0)}
  \MOOJointRow{\{E\mathbin{\Vert} C_{2y}\}}{(-n_{x},n_{y},-n_{z})}{0}{B}{(0,0,0)}{(0,0,0)}
  \MOOJointRow{\{E\mathbin{\Vert} C_{2x}\}}{(n_{x},-n_{y},-n_{z})}{0}{B}{(0,0,0)}{(0,0,0)}
  \MOOJointRow{\{E\mathbin{\Vert} C_{31}^{+}\}}{(n_{z},n_{x},n_{y})}{0}{B}{(0,0,0)}{(0,0,0)}
  \MOOJointRow{\{E\mathbin{\Vert} C_{34}^{+}\}}{(n_{z},-n_{x},-n_{y})}{0}{B}{(0,0,0)}{(0,0,0)}
  \MOOJointRow{\{E\mathbin{\Vert} C_{33}^{+}\}}{(-n_{z},-n_{x},n_{y})}{0}{B}{(0,0,0)}{(0,0,0)}
  \MOOJointRow{\{E\mathbin{\Vert} C_{32}^{+}\}}{(-n_{z},n_{x},-n_{y})}{0}{B}{(0,0,0)}{(0,0,0)}
  \MOOJointRow{\{E\mathbin{\Vert} C_{31}^{-}\}}{(n_{y},n_{z},n_{x})}{0}{B}{(0,0,0)}{(0,0,0)}
  \MOOJointRow{\{E\mathbin{\Vert} C_{33}^{-}\}}{(-n_{y},n_{z},-n_{x})}{0}{B}{(0,0,0)}{(0,0,0)}
  \MOOJointRow{\{E\mathbin{\Vert} C_{32}^{-}\}}{(n_{y},-n_{z},-n_{x})}{0}{B}{(0,0,0)}{(0,0,0)}
  \MOOJointRow{\{E\mathbin{\Vert} C_{34}^{-}\}}{(-n_{y},-n_{z},n_{x})}{0}{B}{(0,0,0)}{(0,0,0)}
  \MOOJointRow{\{C_{2\perp}\Theta\mathbin{\Vert} E\}}{(-n_{x},-n_{y},-n_{z})}{0}{-B}{(0,0,0)}{(0,0,0)}
  \MOOJointRow{\{C_{2\perp}\Theta\mathbin{\Vert} C_{2z}\}}{(n_{x},n_{y},-n_{z})}{0}{-B}{(0,0,0)}{(0,0,0)}
  \MOOJointRow{\{C_{2\perp}\Theta\mathbin{\Vert} C_{2y}\}}{(n_{x},-n_{y},n_{z})}{0}{-B}{(0,0,0)}{(0,0,0)}
  \MOOJointRow{\{C_{2\perp}\Theta\mathbin{\Vert} C_{2x}\}}{(-n_{x},n_{y},n_{z})}{0}{-B}{(0,0,0)}{(0,0,0)}
  \MOOJointRow{\{C_{2\perp}\Theta\mathbin{\Vert} C_{31}^{+}\}}{(-n_{z},-n_{x},-n_{y})}{0}{-B}{(0,0,0)}{(0,0,0)}
  \MOOJointRow{\{C_{2\perp}\Theta\mathbin{\Vert} C_{34}^{+}\}}{(-n_{z},n_{x},n_{y})}{0}{-B}{(0,0,0)}{(0,0,0)}
  \MOOJointRow{\{C_{2\perp}\Theta\mathbin{\Vert} C_{33}^{+}\}}{(n_{z},n_{x},-n_{y})}{0}{-B}{(0,0,0)}{(0,0,0)}
  \MOOJointRow{\{C_{2\perp}\Theta\mathbin{\Vert} C_{32}^{+}\}}{(n_{z},-n_{x},n_{y})}{0}{-B}{(0,0,0)}{(0,0,0)}
  \MOOJointRow{\{C_{2\perp}\Theta\mathbin{\Vert} C_{31}^{-}\}}{(-n_{y},-n_{z},-n_{x})}{0}{-B}{(0,0,0)}{(0,0,0)}
  \MOOJointRow{\{C_{2\perp}\Theta\mathbin{\Vert} C_{33}^{-}\}}{(n_{y},-n_{z},n_{x})}{0}{-B}{(0,0,0)}{(0,0,0)}
  \MOOJointRow{\{C_{2\perp}\Theta\mathbin{\Vert} C_{32}^{-}\}}{(-n_{y},n_{z},n_{x})}{0}{-B}{(0,0,0)}{(0,0,0)}
  \MOOJointRow{\{C_{2\perp}\Theta\mathbin{\Vert} C_{34}^{-}\}}{(n_{y},n_{z},-n_{x})}{0}{-B}{(0,0,0)}{(0,0,0)}
}
\MOOJointEndTable

\MOOJointTable{Wyckoff MOOs and tensorial forms for \mbox{\texttt{200.2.1.1.L}}, \mbox{\texttt{201.2.1.1.L}}, \mbox{\texttt{204.2.1.1.L}}, \mbox{\texttt{204.2.1.2.L}}, \mbox{\texttt{206.2.1.1.L}}}{tab:magnetic-orientation-163,tab:moo-responses-163}
\MOOJointClass{6}{a}{\(G_{a}=\bigl\{\)\(\{E\mathbin{\Vert} E\}\),\allowbreak{} \(\{E\mathbin{\Vert} C_{2x}\}\),\allowbreak{} \(\{E\mathbin{\Vert} I\}\),\allowbreak{} \(\{E\mathbin{\Vert} \sigma_{x}\}\),\allowbreak{} \(\{\Theta\mathbin{\Vert} E\}\),\allowbreak{} \(\{\Theta\mathbin{\Vert} C_{2x}\}\),\allowbreak{} \(\{\Theta\mathbin{\Vert} I\}\),\allowbreak{} \(\{\Theta\mathbin{\Vert} \sigma_{x}\}\),\allowbreak{} \(\{C_{2\perp}\Theta\mathbin{\Vert} C_{2z}\}\),\allowbreak{} \(\{C_{2\perp}\Theta\mathbin{\Vert} C_{2y}\}\),\allowbreak{} \(\{C_{2\perp}\Theta\mathbin{\Vert} \sigma_{z}\}\),\allowbreak{} \(\{C_{2\perp}\Theta\mathbin{\Vert} \sigma_{y}\}\),\allowbreak{} \(\{C_{2\perp}\mathbin{\Vert} C_{2z}\}\),\allowbreak{} \(\{C_{2\perp}\mathbin{\Vert} C_{2y}\}\),\allowbreak{} \(\{C_{2\perp}\mathbin{\Vert} \sigma_{z}\}\),\allowbreak{} \(\{C_{2\perp}\mathbin{\Vert} \sigma_{y}\}\)\(\bigr\}\)}{
  \MOOJointRow{\{E\mathbin{\Vert} E\}}{(1,0,0)}{0}{0}{(0,0,0)}{(0,0,0)}
  \MOOJointRow{\{E\mathbin{\Vert} C_{2z}\}}{(-1,0,0)}{0}{0}{(0,0,0)}{(0,0,0)}
  \MOOJointRow{\{E\mathbin{\Vert} C_{31}^{+}\}}{(0,1,0)}{0}{0}{(0,0,0)}{(0,0,0)}
  \MOOJointRow{\{E\mathbin{\Vert} C_{34}^{+}\}}{(0,-1,0)}{0}{0}{(0,0,0)}{(0,0,0)}
  \MOOJointRow{\{E\mathbin{\Vert} C_{31}^{-}\}}{(0,0,1)}{0}{0}{(0,0,0)}{(0,0,0)}
  \MOOJointRow{\{E\mathbin{\Vert} C_{33}^{-}\}}{(0,0,-1)}{0}{0}{(0,0,0)}{(0,0,0)}
}
\MOOJointClass{8}{b}{\(G_{b}=\bigl\{\)\(\{E\mathbin{\Vert} E\}\),\allowbreak{} \(\{E\mathbin{\Vert} C_{33}^{+}\}\),\allowbreak{} \(\{E\mathbin{\Vert} C_{33}^{-}\}\),\allowbreak{} \(\{E\mathbin{\Vert} I\}\),\allowbreak{} \(\{E\mathbin{\Vert} S_{63}^{-}\}\),\allowbreak{} \(\{E\mathbin{\Vert} S_{63}^{+}\}\),\allowbreak{} \(\{\Theta\mathbin{\Vert} E\}\),\allowbreak{} \(\{\Theta\mathbin{\Vert} C_{33}^{+}\}\),\allowbreak{} \(\{\Theta\mathbin{\Vert} C_{33}^{-}\}\),\allowbreak{} \(\{\Theta\mathbin{\Vert} I\}\),\allowbreak{} \(\{\Theta\mathbin{\Vert} S_{63}^{-}\}\),\allowbreak{} \(\{\Theta\mathbin{\Vert} S_{63}^{+}\}\)\(\bigr\}\)}{
  \MOOJointRow{\{E\mathbin{\Vert} E\}}{(-1,1,1)}{0}{0}{(0,0,0)}{(0,0,0)}
  \MOOJointRow{\{E\mathbin{\Vert} C_{2z}\}}{(1,-1,1)}{0}{0}{(0,0,0)}{(0,0,0)}
  \MOOJointRow{\{E\mathbin{\Vert} C_{2y}\}}{(1,1,-1)}{0}{0}{(0,0,0)}{(0,0,0)}
  \MOOJointRow{\{E\mathbin{\Vert} C_{2x}\}}{(-1,-1,-1)}{0}{0}{(0,0,0)}{(0,0,0)}
  \MOOJointRow{\{C_{2\perp}\Theta\mathbin{\Vert} E\}}{(1,-1,-1)}{0}{0}{(0,0,0)}{(0,0,0)}
  \MOOJointRow{\{C_{2\perp}\Theta\mathbin{\Vert} C_{2z}\}}{(-1,1,-1)}{0}{0}{(0,0,0)}{(0,0,0)}
  \MOOJointRow{\{C_{2\perp}\Theta\mathbin{\Vert} C_{2y}\}}{(-1,-1,1)}{0}{0}{(0,0,0)}{(0,0,0)}
  \MOOJointRow{\{C_{2\perp}\Theta\mathbin{\Vert} C_{2x}\}}{(1,1,1)}{0}{0}{(0,0,0)}{(0,0,0)}
}
\MOOJointClass{12}{c}{\(G_{c}=\bigl\{\)\(\{E\mathbin{\Vert} E\}\),\allowbreak{} \(\{E\mathbin{\Vert} I\}\),\allowbreak{} \(\{\Theta\mathbin{\Vert} E\}\),\allowbreak{} \(\{\Theta\mathbin{\Vert} I\}\),\allowbreak{} \(\{C_{2\perp}\Theta\mathbin{\Vert} C_{2x}\}\),\allowbreak{} \(\{C_{2\perp}\Theta\mathbin{\Vert} \sigma_{x}\}\),\allowbreak{} \(\{C_{2\perp}\mathbin{\Vert} C_{2x}\}\),\allowbreak{} \(\{C_{2\perp}\mathbin{\Vert} \sigma_{x}\}\)\(\bigr\}\)}{
  \MOOJointRow{\{E\mathbin{\Vert} E\}}{(0,n_{y},n_{z})}{0}{0}{(0,0,0)}{(0,0,0)}
  \MOOJointRow{\{E\mathbin{\Vert} C_{2z}\}}{(0,-n_{y},n_{z})}{0}{0}{(0,0,0)}{(0,0,0)}
  \MOOJointRow{\{E\mathbin{\Vert} C_{2y}\}}{(0,n_{y},-n_{z})}{0}{0}{(0,0,0)}{(0,0,0)}
  \MOOJointRow{\{E\mathbin{\Vert} C_{2x}\}}{(0,-n_{y},-n_{z})}{0}{0}{(0,0,0)}{(0,0,0)}
  \MOOJointRow{\{E\mathbin{\Vert} C_{31}^{+}\}}{(n_{z},0,n_{y})}{0}{0}{(0,0,0)}{(0,0,0)}
  \MOOJointRow{\{E\mathbin{\Vert} C_{34}^{+}\}}{(n_{z},0,-n_{y})}{0}{0}{(0,0,0)}{(0,0,0)}
  \MOOJointRow{\{E\mathbin{\Vert} C_{33}^{+}\}}{(-n_{z},0,n_{y})}{0}{0}{(0,0,0)}{(0,0,0)}
  \MOOJointRow{\{E\mathbin{\Vert} C_{32}^{+}\}}{(-n_{z},0,-n_{y})}{0}{0}{(0,0,0)}{(0,0,0)}
  \MOOJointRow{\{E\mathbin{\Vert} C_{31}^{-}\}}{(n_{y},n_{z},0)}{0}{0}{(0,0,0)}{(0,0,0)}
  \MOOJointRow{\{E\mathbin{\Vert} C_{33}^{-}\}}{(-n_{y},n_{z},0)}{0}{0}{(0,0,0)}{(0,0,0)}
  \MOOJointRow{\{E\mathbin{\Vert} C_{32}^{-}\}}{(n_{y},-n_{z},0)}{0}{0}{(0,0,0)}{(0,0,0)}
  \MOOJointRow{\{E\mathbin{\Vert} C_{34}^{-}\}}{(-n_{y},-n_{z},0)}{0}{0}{(0,0,0)}{(0,0,0)}
}
\MOOJointClass{24}{d}{\(G_{d}=\bigl\{\)\(\{E\mathbin{\Vert} E\}\),\allowbreak{} \(\{E\mathbin{\Vert} I\}\),\allowbreak{} \(\{\Theta\mathbin{\Vert} E\}\),\allowbreak{} \(\{\Theta\mathbin{\Vert} I\}\)\(\bigr\}\)}{
  \MOOJointRow{\{E\mathbin{\Vert} E\}}{(n_{x},n_{y},n_{z})}{0}{0}{(0,0,0)}{(0,0,0)}
  \MOOJointRow{\{E\mathbin{\Vert} C_{2z}\}}{(-n_{x},-n_{y},n_{z})}{0}{0}{(0,0,0)}{(0,0,0)}
  \MOOJointRow{\{E\mathbin{\Vert} C_{2y}\}}{(-n_{x},n_{y},-n_{z})}{0}{0}{(0,0,0)}{(0,0,0)}
  \MOOJointRow{\{E\mathbin{\Vert} C_{2x}\}}{(n_{x},-n_{y},-n_{z})}{0}{0}{(0,0,0)}{(0,0,0)}
  \MOOJointRow{\{E\mathbin{\Vert} C_{31}^{+}\}}{(n_{z},n_{x},n_{y})}{0}{0}{(0,0,0)}{(0,0,0)}
  \MOOJointRow{\{E\mathbin{\Vert} C_{34}^{+}\}}{(n_{z},-n_{x},-n_{y})}{0}{0}{(0,0,0)}{(0,0,0)}
  \MOOJointRow{\{E\mathbin{\Vert} C_{33}^{+}\}}{(-n_{z},-n_{x},n_{y})}{0}{0}{(0,0,0)}{(0,0,0)}
  \MOOJointRow{\{E\mathbin{\Vert} C_{32}^{+}\}}{(-n_{z},n_{x},-n_{y})}{0}{0}{(0,0,0)}{(0,0,0)}
  \MOOJointRow{\{E\mathbin{\Vert} C_{31}^{-}\}}{(n_{y},n_{z},n_{x})}{0}{0}{(0,0,0)}{(0,0,0)}
  \MOOJointRow{\{E\mathbin{\Vert} C_{33}^{-}\}}{(-n_{y},n_{z},-n_{x})}{0}{0}{(0,0,0)}{(0,0,0)}
  \MOOJointRow{\{E\mathbin{\Vert} C_{32}^{-}\}}{(n_{y},-n_{z},-n_{x})}{0}{0}{(0,0,0)}{(0,0,0)}
  \MOOJointRow{\{E\mathbin{\Vert} C_{34}^{-}\}}{(-n_{y},-n_{z},n_{x})}{0}{0}{(0,0,0)}{(0,0,0)}
  \MOOJointRow{\{C_{2\perp}\Theta\mathbin{\Vert} E\}}{(-n_{x},-n_{y},-n_{z})}{0}{0}{(0,0,0)}{(0,0,0)}
  \MOOJointRow{\{C_{2\perp}\Theta\mathbin{\Vert} C_{2z}\}}{(n_{x},n_{y},-n_{z})}{0}{0}{(0,0,0)}{(0,0,0)}
  \MOOJointRow{\{C_{2\perp}\Theta\mathbin{\Vert} C_{2y}\}}{(n_{x},-n_{y},n_{z})}{0}{0}{(0,0,0)}{(0,0,0)}
  \MOOJointRow{\{C_{2\perp}\Theta\mathbin{\Vert} C_{2x}\}}{(-n_{x},n_{y},n_{z})}{0}{0}{(0,0,0)}{(0,0,0)}
  \MOOJointRow{\{C_{2\perp}\Theta\mathbin{\Vert} C_{31}^{+}\}}{(-n_{z},-n_{x},-n_{y})}{0}{0}{(0,0,0)}{(0,0,0)}
  \MOOJointRow{\{C_{2\perp}\Theta\mathbin{\Vert} C_{34}^{+}\}}{(-n_{z},n_{x},n_{y})}{0}{0}{(0,0,0)}{(0,0,0)}
  \MOOJointRow{\{C_{2\perp}\Theta\mathbin{\Vert} C_{33}^{+}\}}{(n_{z},n_{x},-n_{y})}{0}{0}{(0,0,0)}{(0,0,0)}
  \MOOJointRow{\{C_{2\perp}\Theta\mathbin{\Vert} C_{32}^{+}\}}{(n_{z},-n_{x},n_{y})}{0}{0}{(0,0,0)}{(0,0,0)}
  \MOOJointRow{\{C_{2\perp}\Theta\mathbin{\Vert} C_{31}^{-}\}}{(-n_{y},-n_{z},-n_{x})}{0}{0}{(0,0,0)}{(0,0,0)}
  \MOOJointRow{\{C_{2\perp}\Theta\mathbin{\Vert} C_{33}^{-}\}}{(n_{y},-n_{z},n_{x})}{0}{0}{(0,0,0)}{(0,0,0)}
  \MOOJointRow{\{C_{2\perp}\Theta\mathbin{\Vert} C_{32}^{-}\}}{(-n_{y},n_{z},n_{x})}{0}{0}{(0,0,0)}{(0,0,0)}
  \MOOJointRow{\{C_{2\perp}\Theta\mathbin{\Vert} C_{34}^{-}\}}{(n_{y},n_{z},-n_{x})}{0}{0}{(0,0,0)}{(0,0,0)}
}
\MOOJointEndTable

\MOOJointTable{Wyckoff MOOs and tensorial forms for \mbox{\texttt{207.1.1.1.L}}, \mbox{\texttt{208.1.1.1.L}}, \mbox{\texttt{209.1.1.1.L}}, \mbox{\texttt{210.1.1.1.L}}, \mbox{\texttt{211.1.1.1.L}}, \mbox{\texttt{212.1.1.1.L}}, \mbox{\texttt{213.1.1.1.L}}, \mbox{\texttt{214.1.1.1.L}}}{tab:magnetic-orientation-164,tab:moo-responses-164}
\MOOJointClass{6}{a}{\(G_{a}=\bigl\{\)\(\{E\mathbin{\Vert} E\}\),\allowbreak{} \(\{E\mathbin{\Vert} C_{2y}\}\),\allowbreak{} \(\{E\mathbin{\Vert} C_{4y}^{+}\}\),\allowbreak{} \(\{E\mathbin{\Vert} C_{4y}^{-}\}\),\allowbreak{} \(\{C_{2\perp}\Theta\mathbin{\Vert} C_{2z}\}\),\allowbreak{} \(\{C_{2\perp}\Theta\mathbin{\Vert} C_{2x}\}\),\allowbreak{} \(\{C_{2\perp}\Theta\mathbin{\Vert} C_{2c}\}\),\allowbreak{} \(\{C_{2\perp}\Theta\mathbin{\Vert} C_{2e}\}\)\(\bigr\}\)}{
  \MOOJointRow{\{E\mathbin{\Vert} E\}}{(0,1,0)}{A}{0}{(0,0,0)}{(0,M_{1},0)}
  \MOOJointRow{\{E\mathbin{\Vert} C_{2z}\}}{(0,-1,0)}{A}{0}{(0,0,0)}{(0,-M_{1},0)}
  \MOOJointRow{\{E\mathbin{\Vert} C_{31}^{+}\}}{(0,0,1)}{A}{0}{(0,0,0)}{(0,0,M_{1})}
  \MOOJointRow{\{E\mathbin{\Vert} C_{34}^{+}\}}{(0,0,-1)}{A}{0}{(0,0,0)}{(0,0,-M_{1})}
  \MOOJointRow{\{E\mathbin{\Vert} C_{31}^{-}\}}{(1,0,0)}{A}{0}{(0,0,0)}{(M_{1},0,0)}
  \MOOJointRow{\{E\mathbin{\Vert} C_{33}^{-}\}}{(-1,0,0)}{A}{0}{(0,0,0)}{(-M_{1},0,0)}
}
\MOOJointClass{8}{b}{\(G_{b}=\bigl\{\)\(\{E\mathbin{\Vert} E\}\),\allowbreak{} \(\{E\mathbin{\Vert} C_{34}^{+}\}\),\allowbreak{} \(\{E\mathbin{\Vert} C_{34}^{-}\}\),\allowbreak{} \(\{C_{2\perp}\Theta\mathbin{\Vert} C_{2a}\}\),\allowbreak{} \(\{C_{2\perp}\Theta\mathbin{\Vert} C_{2d}\}\),\allowbreak{} \(\{C_{2\perp}\Theta\mathbin{\Vert} C_{2e}\}\)\(\bigr\}\)}{
  \MOOJointRow{\{E\mathbin{\Vert} E\}}{(1,-1,1)}{A}{0}{(0,0,0)}{(M_{1},-M_{1},M_{1})}
  \MOOJointRow{\{E\mathbin{\Vert} C_{2z}\}}{(-1,1,1)}{A}{0}{(0,0,0)}{(-M_{1},M_{1},M_{1})}
  \MOOJointRow{\{E\mathbin{\Vert} C_{2y}\}}{(-1,-1,-1)}{A}{0}{(0,0,0)}{(-M_{1},-M_{1},-M_{1})}
  \MOOJointRow{\{E\mathbin{\Vert} C_{2x}\}}{(1,1,-1)}{A}{0}{(0,0,0)}{(M_{1},M_{1},-M_{1})}
  \MOOJointRow{\{E\mathbin{\Vert} C_{2a}\}}{(-1,1,-1)}{A}{0}{(0,0,0)}{(-M_{1},M_{1},-M_{1})}
  \MOOJointRow{\{E\mathbin{\Vert} C_{2b}\}}{(1,-1,-1)}{A}{0}{(0,0,0)}{(M_{1},-M_{1},-M_{1})}
  \MOOJointRow{\{E\mathbin{\Vert} C_{4z}^{-}\}}{(-1,-1,1)}{A}{0}{(0,0,0)}{(-M_{1},-M_{1},M_{1})}
  \MOOJointRow{\{E\mathbin{\Vert} C_{4z}^{+}\}}{(1,1,1)}{A}{0}{(0,0,0)}{(M_{1},M_{1},M_{1})}
}
\MOOJointClass{12}{c}{\(G_{c}=\bigl\{\)\(\{E\mathbin{\Vert} E\}\),\allowbreak{} \(\{E\mathbin{\Vert} C_{2c}\}\),\allowbreak{} \(\{C_{2\perp}\Theta\mathbin{\Vert} C_{2y}\}\),\allowbreak{} \(\{C_{2\perp}\Theta\mathbin{\Vert} C_{2e}\}\)\(\bigr\}\)}{
  \MOOJointRow{\{E\mathbin{\Vert} E\}}{(1,0,1)}{A}{0}{(0,0,0)}{(M_{1},0,M_{1})}
  \MOOJointRow{\{E\mathbin{\Vert} C_{2z}\}}{(-1,0,1)}{A}{0}{(0,0,0)}{(-M_{1},0,M_{1})}
  \MOOJointRow{\{E\mathbin{\Vert} C_{2y}\}}{(-1,0,-1)}{A}{0}{(0,0,0)}{(-M_{1},0,-M_{1})}
  \MOOJointRow{\{E\mathbin{\Vert} C_{2x}\}}{(1,0,-1)}{A}{0}{(0,0,0)}{(M_{1},0,-M_{1})}
  \MOOJointRow{\{E\mathbin{\Vert} C_{31}^{+}\}}{(1,1,0)}{A}{0}{(0,0,0)}{(M_{1},M_{1},0)}
  \MOOJointRow{\{E\mathbin{\Vert} C_{34}^{+}\}}{(1,-1,0)}{A}{0}{(0,0,0)}{(M_{1},-M_{1},0)}
  \MOOJointRow{\{E\mathbin{\Vert} C_{33}^{+}\}}{(-1,-1,0)}{A}{0}{(0,0,0)}{(-M_{1},-M_{1},0)}
  \MOOJointRow{\{E\mathbin{\Vert} C_{32}^{+}\}}{(-1,1,0)}{A}{0}{(0,0,0)}{(-M_{1},M_{1},0)}
  \MOOJointRow{\{E\mathbin{\Vert} C_{31}^{-}\}}{(0,1,1)}{A}{0}{(0,0,0)}{(0,M_{1},M_{1})}
  \MOOJointRow{\{E\mathbin{\Vert} C_{33}^{-}\}}{(0,1,-1)}{A}{0}{(0,0,0)}{(0,M_{1},-M_{1})}
  \MOOJointRow{\{E\mathbin{\Vert} C_{32}^{-}\}}{(0,-1,-1)}{A}{0}{(0,0,0)}{(0,-M_{1},-M_{1})}
  \MOOJointRow{\{E\mathbin{\Vert} C_{34}^{-}\}}{(0,-1,1)}{A}{0}{(0,0,0)}{(0,-M_{1},M_{1})}
}
\MOOJointClass{24}{d}{\(G_{d}=\bigl\{\)\(\{E\mathbin{\Vert} E\}\),\allowbreak{} \(\{C_{2\perp}\Theta\mathbin{\Vert} C_{2y}\}\)\(\bigr\}\)}{
  \MOOJointRow{\{E\mathbin{\Vert} E\}}{(n_{x},0,n_{z})}{A}{0}{(0,P_{1},0)}{(M_{2},0,M_{1})}
  \MOOJointRow{\{E\mathbin{\Vert} C_{2z}\}}{(-n_{x},0,n_{z})}{A}{0}{(0,-P_{1},0)}{(-M_{2},0,M_{1})}
  \MOOJointRow{\{E\mathbin{\Vert} C_{2y}\}}{(-n_{x},0,-n_{z})}{A}{0}{(0,P_{1},0)}{(-M_{2},0,-M_{1})}
  \MOOJointRow{\{E\mathbin{\Vert} C_{2x}\}}{(n_{x},0,-n_{z})}{A}{0}{(0,-P_{1},0)}{(M_{2},0,-M_{1})}
  \MOOJointRow{\{E\mathbin{\Vert} C_{31}^{+}\}}{(n_{z},n_{x},0)}{A}{0}{(0,0,P_{1})}{(M_{1},M_{2},0)}
  \MOOJointRow{\{E\mathbin{\Vert} C_{34}^{+}\}}{(n_{z},-n_{x},0)}{A}{0}{(0,0,-P_{1})}{(M_{1},-M_{2},0)}
  \MOOJointRow{\{E\mathbin{\Vert} C_{33}^{+}\}}{(-n_{z},-n_{x},0)}{A}{0}{(0,0,P_{1})}{(-M_{1},-M_{2},0)}
  \MOOJointRow{\{E\mathbin{\Vert} C_{32}^{+}\}}{(-n_{z},n_{x},0)}{A}{0}{(0,0,-P_{1})}{(-M_{1},M_{2},0)}
  \MOOJointRow{\{E\mathbin{\Vert} C_{31}^{-}\}}{(0,n_{z},n_{x})}{A}{0}{(P_{1},0,0)}{(0,M_{1},M_{2})}
  \MOOJointRow{\{E\mathbin{\Vert} C_{33}^{-}\}}{(0,n_{z},-n_{x})}{A}{0}{(-P_{1},0,0)}{(0,M_{1},-M_{2})}
  \MOOJointRow{\{E\mathbin{\Vert} C_{32}^{-}\}}{(0,-n_{z},-n_{x})}{A}{0}{(P_{1},0,0)}{(0,-M_{1},-M_{2})}
  \MOOJointRow{\{E\mathbin{\Vert} C_{34}^{-}\}}{(0,-n_{z},n_{x})}{A}{0}{(-P_{1},0,0)}{(0,-M_{1},M_{2})}
  \MOOJointRow{\{E\mathbin{\Vert} C_{2a}\}}{(0,n_{x},-n_{z})}{A}{0}{(P_{1},0,0)}{(0,M_{2},-M_{1})}
  \MOOJointRow{\{E\mathbin{\Vert} C_{2b}\}}{(0,-n_{x},-n_{z})}{A}{0}{(-P_{1},0,0)}{(0,-M_{2},-M_{1})}
  \MOOJointRow{\{E\mathbin{\Vert} C_{4z}^{-}\}}{(0,-n_{x},n_{z})}{A}{0}{(P_{1},0,0)}{(0,-M_{2},M_{1})}
  \MOOJointRow{\{E\mathbin{\Vert} C_{4z}^{+}\}}{(0,n_{x},n_{z})}{A}{0}{(-P_{1},0,0)}{(0,M_{2},M_{1})}
  \MOOJointRow{\{E\mathbin{\Vert} C_{4x}^{-}\}}{(n_{x},n_{z},0)}{A}{0}{(0,0,-P_{1})}{(M_{2},M_{1},0)}
  \MOOJointRow{\{E\mathbin{\Vert} C_{2d}\}}{(-n_{x},n_{z},0)}{A}{0}{(0,0,P_{1})}{(-M_{2},M_{1},0)}
  \MOOJointRow{\{E\mathbin{\Vert} C_{2f}\}}{(-n_{x},-n_{z},0)}{A}{0}{(0,0,-P_{1})}{(-M_{2},-M_{1},0)}
  \MOOJointRow{\{E\mathbin{\Vert} C_{4x}^{+}\}}{(n_{x},-n_{z},0)}{A}{0}{(0,0,P_{1})}{(M_{2},-M_{1},0)}
  \MOOJointRow{\{E\mathbin{\Vert} C_{4y}^{+}\}}{(n_{z},0,-n_{x})}{A}{0}{(0,P_{1},0)}{(M_{1},0,-M_{2})}
  \MOOJointRow{\{E\mathbin{\Vert} C_{2c}\}}{(n_{z},0,n_{x})}{A}{0}{(0,-P_{1},0)}{(M_{1},0,M_{2})}
  \MOOJointRow{\{E\mathbin{\Vert} C_{4y}^{-}\}}{(-n_{z},0,n_{x})}{A}{0}{(0,P_{1},0)}{(-M_{1},0,M_{2})}
  \MOOJointRow{\{E\mathbin{\Vert} C_{2e}\}}{(-n_{z},0,-n_{x})}{A}{0}{(0,-P_{1},0)}{(-M_{1},0,-M_{2})}
}
\MOOJointClass{24}{e}{\(G_{e}=\bigl\{\)\(\{E\mathbin{\Vert} E\}\),\allowbreak{} \(\{C_{2\perp}\Theta\mathbin{\Vert} C_{2c}\}\)\(\bigr\}\)}{
  \MOOJointRow{\{E\mathbin{\Vert} E\}}{(n_{x},n_{y},-n_{x})}{A}{0}{(P_{1},0,P_{1})}{(-M_{1},M_{2},M_{1})}
  \MOOJointRow{\{E\mathbin{\Vert} C_{2z}\}}{(-n_{x},-n_{y},-n_{x})}{A}{0}{(-P_{1},0,P_{1})}{(M_{1},-M_{2},M_{1})}
  \MOOJointRow{\{E\mathbin{\Vert} C_{2y}\}}{(-n_{x},n_{y},n_{x})}{A}{0}{(-P_{1},0,-P_{1})}{(M_{1},M_{2},-M_{1})}
  \MOOJointRow{\{E\mathbin{\Vert} C_{2x}\}}{(n_{x},-n_{y},n_{x})}{A}{0}{(P_{1},0,-P_{1})}{(-M_{1},-M_{2},-M_{1})}
  \MOOJointRow{\{E\mathbin{\Vert} C_{31}^{+}\}}{(-n_{x},n_{x},n_{y})}{A}{0}{(P_{1},P_{1},0)}{(M_{1},-M_{1},M_{2})}
  \MOOJointRow{\{E\mathbin{\Vert} C_{34}^{+}\}}{(-n_{x},-n_{x},-n_{y})}{A}{0}{(P_{1},-P_{1},0)}{(M_{1},M_{1},-M_{2})}
  \MOOJointRow{\{E\mathbin{\Vert} C_{33}^{+}\}}{(n_{x},-n_{x},n_{y})}{A}{0}{(-P_{1},-P_{1},0)}{(-M_{1},M_{1},M_{2})}
  \MOOJointRow{\{E\mathbin{\Vert} C_{32}^{+}\}}{(n_{x},n_{x},-n_{y})}{A}{0}{(-P_{1},P_{1},0)}{(-M_{1},-M_{1},-M_{2})}
  \MOOJointRow{\{E\mathbin{\Vert} C_{31}^{-}\}}{(n_{y},-n_{x},n_{x})}{A}{0}{(0,P_{1},P_{1})}{(M_{2},M_{1},-M_{1})}
  \MOOJointRow{\{E\mathbin{\Vert} C_{33}^{-}\}}{(-n_{y},-n_{x},-n_{x})}{A}{0}{(0,P_{1},-P_{1})}{(-M_{2},M_{1},M_{1})}
  \MOOJointRow{\{E\mathbin{\Vert} C_{32}^{-}\}}{(n_{y},n_{x},-n_{x})}{A}{0}{(0,-P_{1},-P_{1})}{(M_{2},-M_{1},M_{1})}
  \MOOJointRow{\{E\mathbin{\Vert} C_{34}^{-}\}}{(-n_{y},n_{x},n_{x})}{A}{0}{(0,-P_{1},P_{1})}{(-M_{2},-M_{1},-M_{1})}
  \MOOJointRow{\{E\mathbin{\Vert} C_{2a}\}}{(n_{y},n_{x},n_{x})}{A}{0}{(0,P_{1},-P_{1})}{(M_{2},-M_{1},-M_{1})}
  \MOOJointRow{\{E\mathbin{\Vert} C_{2b}\}}{(-n_{y},-n_{x},n_{x})}{A}{0}{(0,-P_{1},-P_{1})}{(-M_{2},M_{1},-M_{1})}
  \MOOJointRow{\{E\mathbin{\Vert} C_{4z}^{-}\}}{(n_{y},-n_{x},-n_{x})}{A}{0}{(0,-P_{1},P_{1})}{(M_{2},M_{1},M_{1})}
  \MOOJointRow{\{E\mathbin{\Vert} C_{4z}^{+}\}}{(-n_{y},n_{x},-n_{x})}{A}{0}{(0,P_{1},P_{1})}{(-M_{2},-M_{1},M_{1})}
  \MOOJointRow{\{E\mathbin{\Vert} C_{4x}^{-}\}}{(n_{x},-n_{x},-n_{y})}{A}{0}{(P_{1},P_{1},0)}{(-M_{1},M_{1},-M_{2})}
  \MOOJointRow{\{E\mathbin{\Vert} C_{2d}\}}{(-n_{x},-n_{x},n_{y})}{A}{0}{(-P_{1},P_{1},0)}{(M_{1},M_{1},M_{2})}
  \MOOJointRow{\{E\mathbin{\Vert} C_{2f}\}}{(-n_{x},n_{x},-n_{y})}{A}{0}{(-P_{1},-P_{1},0)}{(M_{1},-M_{1},-M_{2})}
  \MOOJointRow{\{E\mathbin{\Vert} C_{4x}^{+}\}}{(n_{x},n_{x},n_{y})}{A}{0}{(P_{1},-P_{1},0)}{(-M_{1},-M_{1},M_{2})}
  \MOOJointRow{\{E\mathbin{\Vert} C_{4y}^{+}\}}{(-n_{x},n_{y},-n_{x})}{A}{0}{(P_{1},0,-P_{1})}{(M_{1},M_{2},M_{1})}
  \MOOJointRow{\{E\mathbin{\Vert} C_{2c}\}}{(-n_{x},-n_{y},n_{x})}{A}{0}{(P_{1},0,P_{1})}{(M_{1},-M_{2},-M_{1})}
  \MOOJointRow{\{E\mathbin{\Vert} C_{4y}^{-}\}}{(n_{x},n_{y},n_{x})}{A}{0}{(-P_{1},0,P_{1})}{(-M_{1},M_{2},-M_{1})}
  \MOOJointRow{\{E\mathbin{\Vert} C_{2e}\}}{(n_{x},-n_{y},-n_{x})}{A}{0}{(-P_{1},0,-P_{1})}{(-M_{1},-M_{2},M_{1})}
}
\MOOJointClass{48}{f}{\(G_{f}=\bigl\{\)\(\{E\mathbin{\Vert} E\}\)\(\bigr\}\)}{
  \MOOJointRow{\{E\mathbin{\Vert} E\}}{(n_{x},n_{y},n_{z})}{A}{B}{(P_{3},P_{2},P_{1})}{(M_{3},M_{2},M_{1})}
  \MOOJointRow{\{E\mathbin{\Vert} C_{2z}\}}{(-n_{x},-n_{y},n_{z})}{A}{B}{(-P_{3},-P_{2},P_{1})}{(-M_{3},-M_{2},M_{1})}
  \MOOJointRow{\{E\mathbin{\Vert} C_{2y}\}}{(-n_{x},n_{y},-n_{z})}{A}{B}{(-P_{3},P_{2},-P_{1})}{(-M_{3},M_{2},-M_{1})}
  \MOOJointRow{\{E\mathbin{\Vert} C_{2x}\}}{(n_{x},-n_{y},-n_{z})}{A}{B}{(P_{3},-P_{2},-P_{1})}{(M_{3},-M_{2},-M_{1})}
  \MOOJointRow{\{E\mathbin{\Vert} C_{31}^{+}\}}{(n_{z},n_{x},n_{y})}{A}{B}{(P_{1},P_{3},P_{2})}{(M_{1},M_{3},M_{2})}
  \MOOJointRow{\{E\mathbin{\Vert} C_{34}^{+}\}}{(n_{z},-n_{x},-n_{y})}{A}{B}{(P_{1},-P_{3},-P_{2})}{(M_{1},-M_{3},-M_{2})}
  \MOOJointRow{\{E\mathbin{\Vert} C_{33}^{+}\}}{(-n_{z},-n_{x},n_{y})}{A}{B}{(-P_{1},-P_{3},P_{2})}{(-M_{1},-M_{3},M_{2})}
  \MOOJointRow{\{E\mathbin{\Vert} C_{32}^{+}\}}{(-n_{z},n_{x},-n_{y})}{A}{B}{(-P_{1},P_{3},-P_{2})}{(-M_{1},M_{3},-M_{2})}
  \MOOJointRow{\{E\mathbin{\Vert} C_{31}^{-}\}}{(n_{y},n_{z},n_{x})}{A}{B}{(P_{2},P_{1},P_{3})}{(M_{2},M_{1},M_{3})}
  \MOOJointRow{\{E\mathbin{\Vert} C_{33}^{-}\}}{(-n_{y},n_{z},-n_{x})}{A}{B}{(-P_{2},P_{1},-P_{3})}{(-M_{2},M_{1},-M_{3})}
  \MOOJointRow{\{E\mathbin{\Vert} C_{32}^{-}\}}{(n_{y},-n_{z},-n_{x})}{A}{B}{(P_{2},-P_{1},-P_{3})}{(M_{2},-M_{1},-M_{3})}
  \MOOJointRow{\{E\mathbin{\Vert} C_{34}^{-}\}}{(-n_{y},-n_{z},n_{x})}{A}{B}{(-P_{2},-P_{1},P_{3})}{(-M_{2},-M_{1},M_{3})}
  \MOOJointRow{\{E\mathbin{\Vert} C_{2a}\}}{(n_{y},n_{x},-n_{z})}{A}{B}{(P_{2},P_{3},-P_{1})}{(M_{2},M_{3},-M_{1})}
  \MOOJointRow{\{E\mathbin{\Vert} C_{2b}\}}{(-n_{y},-n_{x},-n_{z})}{A}{B}{(-P_{2},-P_{3},-P_{1})}{(-M_{2},-M_{3},-M_{1})}
  \MOOJointRow{\{E\mathbin{\Vert} C_{4z}^{-}\}}{(n_{y},-n_{x},n_{z})}{A}{B}{(P_{2},-P_{3},P_{1})}{(M_{2},-M_{3},M_{1})}
  \MOOJointRow{\{E\mathbin{\Vert} C_{4z}^{+}\}}{(-n_{y},n_{x},n_{z})}{A}{B}{(-P_{2},P_{3},P_{1})}{(-M_{2},M_{3},M_{1})}
  \MOOJointRow{\{E\mathbin{\Vert} C_{4x}^{-}\}}{(n_{x},n_{z},-n_{y})}{A}{B}{(P_{3},P_{1},-P_{2})}{(M_{3},M_{1},-M_{2})}
  \MOOJointRow{\{E\mathbin{\Vert} C_{2d}\}}{(-n_{x},n_{z},n_{y})}{A}{B}{(-P_{3},P_{1},P_{2})}{(-M_{3},M_{1},M_{2})}
  \MOOJointRow{\{E\mathbin{\Vert} C_{2f}\}}{(-n_{x},-n_{z},-n_{y})}{A}{B}{(-P_{3},-P_{1},-P_{2})}{(-M_{3},-M_{1},-M_{2})}
  \MOOJointRow{\{E\mathbin{\Vert} C_{4x}^{+}\}}{(n_{x},-n_{z},n_{y})}{A}{B}{(P_{3},-P_{1},P_{2})}{(M_{3},-M_{1},M_{2})}
  \MOOJointRow{\{E\mathbin{\Vert} C_{4y}^{+}\}}{(n_{z},n_{y},-n_{x})}{A}{B}{(P_{1},P_{2},-P_{3})}{(M_{1},M_{2},-M_{3})}
  \MOOJointRow{\{E\mathbin{\Vert} C_{2c}\}}{(n_{z},-n_{y},n_{x})}{A}{B}{(P_{1},-P_{2},P_{3})}{(M_{1},-M_{2},M_{3})}
  \MOOJointRow{\{E\mathbin{\Vert} C_{4y}^{-}\}}{(-n_{z},n_{y},n_{x})}{A}{B}{(-P_{1},P_{2},P_{3})}{(-M_{1},M_{2},M_{3})}
  \MOOJointRow{\{E\mathbin{\Vert} C_{2e}\}}{(-n_{z},-n_{y},-n_{x})}{A}{B}{(-P_{1},-P_{2},-P_{3})}{(-M_{1},-M_{2},-M_{3})}
  \MOOJointRow{\{C_{2\perp}\Theta\mathbin{\Vert} E\}}{(-n_{x},-n_{y},-n_{z})}{A}{-B}{(P_{3},P_{2},P_{1})}{(-M_{3},-M_{2},-M_{1})}
  \MOOJointRow{\{C_{2\perp}\Theta\mathbin{\Vert} C_{2z}\}}{(n_{x},n_{y},-n_{z})}{A}{-B}{(-P_{3},-P_{2},P_{1})}{(M_{3},M_{2},-M_{1})}
  \MOOJointRow{\{C_{2\perp}\Theta\mathbin{\Vert} C_{2y}\}}{(n_{x},-n_{y},n_{z})}{A}{-B}{(-P_{3},P_{2},-P_{1})}{(M_{3},-M_{2},M_{1})}
  \MOOJointRow{\{C_{2\perp}\Theta\mathbin{\Vert} C_{2x}\}}{(-n_{x},n_{y},n_{z})}{A}{-B}{(P_{3},-P_{2},-P_{1})}{(-M_{3},M_{2},M_{1})}
  \MOOJointRow{\{C_{2\perp}\Theta\mathbin{\Vert} C_{31}^{+}\}}{(-n_{z},-n_{x},-n_{y})}{A}{-B}{(P_{1},P_{3},P_{2})}{(-M_{1},-M_{3},-M_{2})}
  \MOOJointRow{\{C_{2\perp}\Theta\mathbin{\Vert} C_{34}^{+}\}}{(-n_{z},n_{x},n_{y})}{A}{-B}{(P_{1},-P_{3},-P_{2})}{(-M_{1},M_{3},M_{2})}
  \MOOJointRow{\{C_{2\perp}\Theta\mathbin{\Vert} C_{33}^{+}\}}{(n_{z},n_{x},-n_{y})}{A}{-B}{(-P_{1},-P_{3},P_{2})}{(M_{1},M_{3},-M_{2})}
  \MOOJointRow{\{C_{2\perp}\Theta\mathbin{\Vert} C_{32}^{+}\}}{(n_{z},-n_{x},n_{y})}{A}{-B}{(-P_{1},P_{3},-P_{2})}{(M_{1},-M_{3},M_{2})}
  \MOOJointRow{\{C_{2\perp}\Theta\mathbin{\Vert} C_{31}^{-}\}}{(-n_{y},-n_{z},-n_{x})}{A}{-B}{(P_{2},P_{1},P_{3})}{(-M_{2},-M_{1},-M_{3})}
  \MOOJointRow{\{C_{2\perp}\Theta\mathbin{\Vert} C_{33}^{-}\}}{(n_{y},-n_{z},n_{x})}{A}{-B}{(-P_{2},P_{1},-P_{3})}{(M_{2},-M_{1},M_{3})}
  \MOOJointRow{\{C_{2\perp}\Theta\mathbin{\Vert} C_{32}^{-}\}}{(-n_{y},n_{z},n_{x})}{A}{-B}{(P_{2},-P_{1},-P_{3})}{(-M_{2},M_{1},M_{3})}
  \MOOJointRow{\{C_{2\perp}\Theta\mathbin{\Vert} C_{34}^{-}\}}{(n_{y},n_{z},-n_{x})}{A}{-B}{(-P_{2},-P_{1},P_{3})}{(M_{2},M_{1},-M_{3})}
  \MOOJointRow{\{C_{2\perp}\Theta\mathbin{\Vert} C_{2a}\}}{(-n_{y},-n_{x},n_{z})}{A}{-B}{(P_{2},P_{3},-P_{1})}{(-M_{2},-M_{3},M_{1})}
  \MOOJointRow{\{C_{2\perp}\Theta\mathbin{\Vert} C_{2b}\}}{(n_{y},n_{x},n_{z})}{A}{-B}{(-P_{2},-P_{3},-P_{1})}{(M_{2},M_{3},M_{1})}
  \MOOJointRow{\{C_{2\perp}\Theta\mathbin{\Vert} C_{4z}^{-}\}}{(-n_{y},n_{x},-n_{z})}{A}{-B}{(P_{2},-P_{3},P_{1})}{(-M_{2},M_{3},-M_{1})}
  \MOOJointRow{\{C_{2\perp}\Theta\mathbin{\Vert} C_{4z}^{+}\}}{(n_{y},-n_{x},-n_{z})}{A}{-B}{(-P_{2},P_{3},P_{1})}{(M_{2},-M_{3},-M_{1})}
  \MOOJointRow{\{C_{2\perp}\Theta\mathbin{\Vert} C_{4x}^{-}\}}{(-n_{x},-n_{z},n_{y})}{A}{-B}{(P_{3},P_{1},-P_{2})}{(-M_{3},-M_{1},M_{2})}
  \MOOJointRow{\{C_{2\perp}\Theta\mathbin{\Vert} C_{2d}\}}{(n_{x},-n_{z},-n_{y})}{A}{-B}{(-P_{3},P_{1},P_{2})}{(M_{3},-M_{1},-M_{2})}
  \MOOJointRow{\{C_{2\perp}\Theta\mathbin{\Vert} C_{2f}\}}{(n_{x},n_{z},n_{y})}{A}{-B}{(-P_{3},-P_{1},-P_{2})}{(M_{3},M_{1},M_{2})}
  \MOOJointRow{\{C_{2\perp}\Theta\mathbin{\Vert} C_{4x}^{+}\}}{(-n_{x},n_{z},-n_{y})}{A}{-B}{(P_{3},-P_{1},P_{2})}{(-M_{3},M_{1},-M_{2})}
  \MOOJointRow{\{C_{2\perp}\Theta\mathbin{\Vert} C_{4y}^{+}\}}{(-n_{z},-n_{y},n_{x})}{A}{-B}{(P_{1},P_{2},-P_{3})}{(-M_{1},-M_{2},M_{3})}
  \MOOJointRow{\{C_{2\perp}\Theta\mathbin{\Vert} C_{2c}\}}{(-n_{z},n_{y},-n_{x})}{A}{-B}{(P_{1},-P_{2},P_{3})}{(-M_{1},M_{2},-M_{3})}
  \MOOJointRow{\{C_{2\perp}\Theta\mathbin{\Vert} C_{4y}^{-}\}}{(n_{z},-n_{y},-n_{x})}{A}{-B}{(-P_{1},P_{2},P_{3})}{(M_{1},-M_{2},-M_{3})}
  \MOOJointRow{\{C_{2\perp}\Theta\mathbin{\Vert} C_{2e}\}}{(n_{z},n_{y},n_{x})}{A}{-B}{(-P_{1},-P_{2},-P_{3})}{(M_{1},M_{2},M_{3})}
}
\MOOJointEndTable

\MOOJointTable{Wyckoff MOOs and tensorial forms for \mbox{\texttt{207.1.2.1.L}}, \mbox{\texttt{208.1.2.1.L}}, \mbox{\texttt{209.1.2.1.L}}, \mbox{\texttt{210.1.2.1.L}}, \mbox{\texttt{211.1.2.1.L}}, \mbox{\texttt{212.1.2.1.L}}, \mbox{\texttt{213.1.2.1.L}}, \mbox{\texttt{214.1.2.1.L}}}{tab:magnetic-orientation-165,tab:moo-responses-165}
\MOOJointClass{6}{a}{\(G_{a}=\bigl\{\)\(\{E\mathbin{\Vert} E\}\),\allowbreak{} \(\{E\mathbin{\Vert} C_{2y}\}\),\allowbreak{} \(\{\Theta\mathbin{\Vert} C_{4y}^{+}\}\),\allowbreak{} \(\{\Theta\mathbin{\Vert} C_{4y}^{-}\}\),\allowbreak{} \(\{C_{2\perp}\Theta\mathbin{\Vert} C_{2z}\}\),\allowbreak{} \(\{C_{2\perp}\Theta\mathbin{\Vert} C_{2x}\}\),\allowbreak{} \(\{C_{2\perp}\mathbin{\Vert} C_{2c}\}\),\allowbreak{} \(\{C_{2\perp}\mathbin{\Vert} C_{2e}\}\)\(\bigr\}\)}{
  \MOOJointRow{\{E\mathbin{\Vert} E\}}{(0,1,0)}{A}{0}{(0,0,0)}{(0,0,0)}
  \MOOJointRow{\{E\mathbin{\Vert} C_{2z}\}}{(0,-1,0)}{A}{0}{(0,0,0)}{(0,0,0)}
  \MOOJointRow{\{E\mathbin{\Vert} C_{31}^{+}\}}{(0,0,1)}{A}{0}{(0,0,0)}{(0,0,0)}
  \MOOJointRow{\{E\mathbin{\Vert} C_{34}^{+}\}}{(0,0,-1)}{A}{0}{(0,0,0)}{(0,0,0)}
  \MOOJointRow{\{E\mathbin{\Vert} C_{31}^{-}\}}{(1,0,0)}{A}{0}{(0,0,0)}{(0,0,0)}
  \MOOJointRow{\{E\mathbin{\Vert} C_{33}^{-}\}}{(-1,0,0)}{A}{0}{(0,0,0)}{(0,0,0)}
}
\MOOJointClass{8}{b}{\(G_{b}=\bigl\{\)\(\{E\mathbin{\Vert} E\}\),\allowbreak{} \(\{E\mathbin{\Vert} C_{34}^{+}\}\),\allowbreak{} \(\{E\mathbin{\Vert} C_{34}^{-}\}\),\allowbreak{} \(\{C_{2\perp}\mathbin{\Vert} C_{2a}\}\),\allowbreak{} \(\{C_{2\perp}\mathbin{\Vert} C_{2d}\}\),\allowbreak{} \(\{C_{2\perp}\mathbin{\Vert} C_{2e}\}\)\(\bigr\}\)}{
  \MOOJointRow{\{E\mathbin{\Vert} E\}}{(1,-1,1)}{A}{B}{(0,0,0)}{(0,0,0)}
  \MOOJointRow{\{E\mathbin{\Vert} C_{2z}\}}{(-1,1,1)}{A}{B}{(0,0,0)}{(0,0,0)}
  \MOOJointRow{\{E\mathbin{\Vert} C_{2y}\}}{(-1,-1,-1)}{A}{B}{(0,0,0)}{(0,0,0)}
  \MOOJointRow{\{E\mathbin{\Vert} C_{2x}\}}{(1,1,-1)}{A}{B}{(0,0,0)}{(0,0,0)}
  \MOOJointRow{\{\Theta\mathbin{\Vert} C_{2a}\}}{(-1,1,-1)}{A}{-B}{(0,0,0)}{(0,0,0)}
  \MOOJointRow{\{\Theta\mathbin{\Vert} C_{2b}\}}{(1,-1,-1)}{A}{-B}{(0,0,0)}{(0,0,0)}
  \MOOJointRow{\{\Theta\mathbin{\Vert} C_{4z}^{-}\}}{(-1,-1,1)}{A}{-B}{(0,0,0)}{(0,0,0)}
  \MOOJointRow{\{\Theta\mathbin{\Vert} C_{4z}^{+}\}}{(1,1,1)}{A}{-B}{(0,0,0)}{(0,0,0)}
}
\MOOJointClass{12}{c}{\(G_{c}=\bigl\{\)\(\{E\mathbin{\Vert} E\}\),\allowbreak{} \(\{\Theta\mathbin{\Vert} C_{2c}\}\),\allowbreak{} \(\{C_{2\perp}\Theta\mathbin{\Vert} C_{2y}\}\),\allowbreak{} \(\{C_{2\perp}\mathbin{\Vert} C_{2e}\}\)\(\bigr\}\)}{
  \MOOJointRow{\{E\mathbin{\Vert} E\}}{(1,0,1)}{A}{0}{(0,0,0)}{(-M_{1},0,M_{1})}
  \MOOJointRow{\{E\mathbin{\Vert} C_{2z}\}}{(-1,0,1)}{A}{0}{(0,0,0)}{(M_{1},0,M_{1})}
  \MOOJointRow{\{E\mathbin{\Vert} C_{2y}\}}{(-1,0,-1)}{A}{0}{(0,0,0)}{(M_{1},0,-M_{1})}
  \MOOJointRow{\{E\mathbin{\Vert} C_{2x}\}}{(1,0,-1)}{A}{0}{(0,0,0)}{(-M_{1},0,-M_{1})}
  \MOOJointRow{\{E\mathbin{\Vert} C_{31}^{+}\}}{(1,1,0)}{A}{0}{(0,0,0)}{(M_{1},-M_{1},0)}
  \MOOJointRow{\{E\mathbin{\Vert} C_{34}^{+}\}}{(1,-1,0)}{A}{0}{(0,0,0)}{(M_{1},M_{1},0)}
  \MOOJointRow{\{E\mathbin{\Vert} C_{33}^{+}\}}{(-1,-1,0)}{A}{0}{(0,0,0)}{(-M_{1},M_{1},0)}
  \MOOJointRow{\{E\mathbin{\Vert} C_{32}^{+}\}}{(-1,1,0)}{A}{0}{(0,0,0)}{(-M_{1},-M_{1},0)}
  \MOOJointRow{\{E\mathbin{\Vert} C_{31}^{-}\}}{(0,1,1)}{A}{0}{(0,0,0)}{(0,M_{1},-M_{1})}
  \MOOJointRow{\{E\mathbin{\Vert} C_{33}^{-}\}}{(0,1,-1)}{A}{0}{(0,0,0)}{(0,M_{1},M_{1})}
  \MOOJointRow{\{E\mathbin{\Vert} C_{32}^{-}\}}{(0,-1,-1)}{A}{0}{(0,0,0)}{(0,-M_{1},M_{1})}
  \MOOJointRow{\{E\mathbin{\Vert} C_{34}^{-}\}}{(0,-1,1)}{A}{0}{(0,0,0)}{(0,-M_{1},-M_{1})}
}
\MOOJointClass{24}{d}{\(G_{d}=\bigl\{\)\(\{E\mathbin{\Vert} E\}\),\allowbreak{} \(\{C_{2\perp}\Theta\mathbin{\Vert} C_{2y}\}\)\(\bigr\}\)}{
  \MOOJointRow{\{E\mathbin{\Vert} E\}}{(n_{x},0,n_{z})}{A}{0}{(0,P_{1},0)}{(M_{2},0,M_{1})}
  \MOOJointRow{\{E\mathbin{\Vert} C_{2z}\}}{(-n_{x},0,n_{z})}{A}{0}{(0,-P_{1},0)}{(-M_{2},0,M_{1})}
  \MOOJointRow{\{E\mathbin{\Vert} C_{2y}\}}{(-n_{x},0,-n_{z})}{A}{0}{(0,P_{1},0)}{(-M_{2},0,-M_{1})}
  \MOOJointRow{\{E\mathbin{\Vert} C_{2x}\}}{(n_{x},0,-n_{z})}{A}{0}{(0,-P_{1},0)}{(M_{2},0,-M_{1})}
  \MOOJointRow{\{E\mathbin{\Vert} C_{31}^{+}\}}{(n_{z},n_{x},0)}{A}{0}{(0,0,P_{1})}{(M_{1},M_{2},0)}
  \MOOJointRow{\{E\mathbin{\Vert} C_{34}^{+}\}}{(n_{z},-n_{x},0)}{A}{0}{(0,0,-P_{1})}{(M_{1},-M_{2},0)}
  \MOOJointRow{\{E\mathbin{\Vert} C_{33}^{+}\}}{(-n_{z},-n_{x},0)}{A}{0}{(0,0,P_{1})}{(-M_{1},-M_{2},0)}
  \MOOJointRow{\{E\mathbin{\Vert} C_{32}^{+}\}}{(-n_{z},n_{x},0)}{A}{0}{(0,0,-P_{1})}{(-M_{1},M_{2},0)}
  \MOOJointRow{\{E\mathbin{\Vert} C_{31}^{-}\}}{(0,n_{z},n_{x})}{A}{0}{(P_{1},0,0)}{(0,M_{1},M_{2})}
  \MOOJointRow{\{E\mathbin{\Vert} C_{33}^{-}\}}{(0,n_{z},-n_{x})}{A}{0}{(-P_{1},0,0)}{(0,M_{1},-M_{2})}
  \MOOJointRow{\{E\mathbin{\Vert} C_{32}^{-}\}}{(0,-n_{z},-n_{x})}{A}{0}{(P_{1},0,0)}{(0,-M_{1},-M_{2})}
  \MOOJointRow{\{E\mathbin{\Vert} C_{34}^{-}\}}{(0,-n_{z},n_{x})}{A}{0}{(-P_{1},0,0)}{(0,-M_{1},M_{2})}
  \MOOJointRow{\{\Theta\mathbin{\Vert} C_{2a}\}}{(0,n_{x},-n_{z})}{A}{0}{(P_{1},0,0)}{(0,-M_{2},M_{1})}
  \MOOJointRow{\{\Theta\mathbin{\Vert} C_{2b}\}}{(0,-n_{x},-n_{z})}{A}{0}{(-P_{1},0,0)}{(0,M_{2},M_{1})}
  \MOOJointRow{\{\Theta\mathbin{\Vert} C_{4z}^{-}\}}{(0,-n_{x},n_{z})}{A}{0}{(P_{1},0,0)}{(0,M_{2},-M_{1})}
  \MOOJointRow{\{\Theta\mathbin{\Vert} C_{4z}^{+}\}}{(0,n_{x},n_{z})}{A}{0}{(-P_{1},0,0)}{(0,-M_{2},-M_{1})}
  \MOOJointRow{\{\Theta\mathbin{\Vert} C_{4x}^{-}\}}{(n_{x},n_{z},0)}{A}{0}{(0,0,-P_{1})}{(-M_{2},-M_{1},0)}
  \MOOJointRow{\{\Theta\mathbin{\Vert} C_{2d}\}}{(-n_{x},n_{z},0)}{A}{0}{(0,0,P_{1})}{(M_{2},-M_{1},0)}
  \MOOJointRow{\{\Theta\mathbin{\Vert} C_{2f}\}}{(-n_{x},-n_{z},0)}{A}{0}{(0,0,-P_{1})}{(M_{2},M_{1},0)}
  \MOOJointRow{\{\Theta\mathbin{\Vert} C_{4x}^{+}\}}{(n_{x},-n_{z},0)}{A}{0}{(0,0,P_{1})}{(-M_{2},M_{1},0)}
  \MOOJointRow{\{\Theta\mathbin{\Vert} C_{4y}^{+}\}}{(n_{z},0,-n_{x})}{A}{0}{(0,P_{1},0)}{(-M_{1},0,M_{2})}
  \MOOJointRow{\{\Theta\mathbin{\Vert} C_{2c}\}}{(n_{z},0,n_{x})}{A}{0}{(0,-P_{1},0)}{(-M_{1},0,-M_{2})}
  \MOOJointRow{\{\Theta\mathbin{\Vert} C_{4y}^{-}\}}{(-n_{z},0,n_{x})}{A}{0}{(0,P_{1},0)}{(M_{1},0,-M_{2})}
  \MOOJointRow{\{\Theta\mathbin{\Vert} C_{2e}\}}{(-n_{z},0,-n_{x})}{A}{0}{(0,-P_{1},0)}{(M_{1},0,M_{2})}
}
\MOOJointClass{24}{e}{\(G_{e}=\bigl\{\)\(\{E\mathbin{\Vert} E\}\),\allowbreak{} \(\{C_{2\perp}\mathbin{\Vert} C_{2c}\}\)\(\bigr\}\)}{
  \MOOJointRow{\{E\mathbin{\Vert} E\}}{(n_{x},n_{y},-n_{x})}{A}{B}{(P_{1},0,P_{1})}{(M_{1},0,M_{1})}
  \MOOJointRow{\{E\mathbin{\Vert} C_{2z}\}}{(-n_{x},-n_{y},-n_{x})}{A}{B}{(-P_{1},0,P_{1})}{(-M_{1},0,M_{1})}
  \MOOJointRow{\{E\mathbin{\Vert} C_{2y}\}}{(-n_{x},n_{y},n_{x})}{A}{B}{(-P_{1},0,-P_{1})}{(-M_{1},0,-M_{1})}
  \MOOJointRow{\{E\mathbin{\Vert} C_{2x}\}}{(n_{x},-n_{y},n_{x})}{A}{B}{(P_{1},0,-P_{1})}{(M_{1},0,-M_{1})}
  \MOOJointRow{\{E\mathbin{\Vert} C_{31}^{+}\}}{(-n_{x},n_{x},n_{y})}{A}{B}{(P_{1},P_{1},0)}{(M_{1},M_{1},0)}
  \MOOJointRow{\{E\mathbin{\Vert} C_{34}^{+}\}}{(-n_{x},-n_{x},-n_{y})}{A}{B}{(P_{1},-P_{1},0)}{(M_{1},-M_{1},0)}
  \MOOJointRow{\{E\mathbin{\Vert} C_{33}^{+}\}}{(n_{x},-n_{x},n_{y})}{A}{B}{(-P_{1},-P_{1},0)}{(-M_{1},-M_{1},0)}
  \MOOJointRow{\{E\mathbin{\Vert} C_{32}^{+}\}}{(n_{x},n_{x},-n_{y})}{A}{B}{(-P_{1},P_{1},0)}{(-M_{1},M_{1},0)}
  \MOOJointRow{\{E\mathbin{\Vert} C_{31}^{-}\}}{(n_{y},-n_{x},n_{x})}{A}{B}{(0,P_{1},P_{1})}{(0,M_{1},M_{1})}
  \MOOJointRow{\{E\mathbin{\Vert} C_{33}^{-}\}}{(-n_{y},-n_{x},-n_{x})}{A}{B}{(0,P_{1},-P_{1})}{(0,M_{1},-M_{1})}
  \MOOJointRow{\{E\mathbin{\Vert} C_{32}^{-}\}}{(n_{y},n_{x},-n_{x})}{A}{B}{(0,-P_{1},-P_{1})}{(0,-M_{1},-M_{1})}
  \MOOJointRow{\{E\mathbin{\Vert} C_{34}^{-}\}}{(-n_{y},n_{x},n_{x})}{A}{B}{(0,-P_{1},P_{1})}{(0,-M_{1},M_{1})}
  \MOOJointRow{\{\Theta\mathbin{\Vert} C_{2a}\}}{(n_{y},n_{x},n_{x})}{A}{-B}{(0,P_{1},-P_{1})}{(0,-M_{1},M_{1})}
  \MOOJointRow{\{\Theta\mathbin{\Vert} C_{2b}\}}{(-n_{y},-n_{x},n_{x})}{A}{-B}{(0,-P_{1},-P_{1})}{(0,M_{1},M_{1})}
  \MOOJointRow{\{\Theta\mathbin{\Vert} C_{4z}^{-}\}}{(n_{y},-n_{x},-n_{x})}{A}{-B}{(0,-P_{1},P_{1})}{(0,M_{1},-M_{1})}
  \MOOJointRow{\{\Theta\mathbin{\Vert} C_{4z}^{+}\}}{(-n_{y},n_{x},-n_{x})}{A}{-B}{(0,P_{1},P_{1})}{(0,-M_{1},-M_{1})}
  \MOOJointRow{\{\Theta\mathbin{\Vert} C_{4x}^{-}\}}{(n_{x},-n_{x},-n_{y})}{A}{-B}{(P_{1},P_{1},0)}{(-M_{1},-M_{1},0)}
  \MOOJointRow{\{\Theta\mathbin{\Vert} C_{2d}\}}{(-n_{x},-n_{x},n_{y})}{A}{-B}{(-P_{1},P_{1},0)}{(M_{1},-M_{1},0)}
  \MOOJointRow{\{\Theta\mathbin{\Vert} C_{2f}\}}{(-n_{x},n_{x},-n_{y})}{A}{-B}{(-P_{1},-P_{1},0)}{(M_{1},M_{1},0)}
  \MOOJointRow{\{\Theta\mathbin{\Vert} C_{4x}^{+}\}}{(n_{x},n_{x},n_{y})}{A}{-B}{(P_{1},-P_{1},0)}{(-M_{1},M_{1},0)}
  \MOOJointRow{\{\Theta\mathbin{\Vert} C_{4y}^{+}\}}{(-n_{x},n_{y},-n_{x})}{A}{-B}{(P_{1},0,-P_{1})}{(-M_{1},0,M_{1})}
  \MOOJointRow{\{\Theta\mathbin{\Vert} C_{2c}\}}{(-n_{x},-n_{y},n_{x})}{A}{-B}{(P_{1},0,P_{1})}{(-M_{1},0,-M_{1})}
  \MOOJointRow{\{\Theta\mathbin{\Vert} C_{4y}^{-}\}}{(n_{x},n_{y},n_{x})}{A}{-B}{(-P_{1},0,P_{1})}{(M_{1},0,-M_{1})}
  \MOOJointRow{\{\Theta\mathbin{\Vert} C_{2e}\}}{(n_{x},-n_{y},-n_{x})}{A}{-B}{(-P_{1},0,-P_{1})}{(M_{1},0,M_{1})}
}
\MOOJointClass{48}{f}{\(G_{f}=\bigl\{\)\(\{E\mathbin{\Vert} E\}\)\(\bigr\}\)}{
  \MOOJointRow{\{E\mathbin{\Vert} E\}}{(n_{x},n_{y},n_{z})}{A}{B}{(P_{3},P_{2},P_{1})}{(M_{3},M_{2},M_{1})}
  \MOOJointRow{\{E\mathbin{\Vert} C_{2z}\}}{(-n_{x},-n_{y},n_{z})}{A}{B}{(-P_{3},-P_{2},P_{1})}{(-M_{3},-M_{2},M_{1})}
  \MOOJointRow{\{E\mathbin{\Vert} C_{2y}\}}{(-n_{x},n_{y},-n_{z})}{A}{B}{(-P_{3},P_{2},-P_{1})}{(-M_{3},M_{2},-M_{1})}
  \MOOJointRow{\{E\mathbin{\Vert} C_{2x}\}}{(n_{x},-n_{y},-n_{z})}{A}{B}{(P_{3},-P_{2},-P_{1})}{(M_{3},-M_{2},-M_{1})}
  \MOOJointRow{\{E\mathbin{\Vert} C_{31}^{+}\}}{(n_{z},n_{x},n_{y})}{A}{B}{(P_{1},P_{3},P_{2})}{(M_{1},M_{3},M_{2})}
  \MOOJointRow{\{E\mathbin{\Vert} C_{34}^{+}\}}{(n_{z},-n_{x},-n_{y})}{A}{B}{(P_{1},-P_{3},-P_{2})}{(M_{1},-M_{3},-M_{2})}
  \MOOJointRow{\{E\mathbin{\Vert} C_{33}^{+}\}}{(-n_{z},-n_{x},n_{y})}{A}{B}{(-P_{1},-P_{3},P_{2})}{(-M_{1},-M_{3},M_{2})}
  \MOOJointRow{\{E\mathbin{\Vert} C_{32}^{+}\}}{(-n_{z},n_{x},-n_{y})}{A}{B}{(-P_{1},P_{3},-P_{2})}{(-M_{1},M_{3},-M_{2})}
  \MOOJointRow{\{E\mathbin{\Vert} C_{31}^{-}\}}{(n_{y},n_{z},n_{x})}{A}{B}{(P_{2},P_{1},P_{3})}{(M_{2},M_{1},M_{3})}
  \MOOJointRow{\{E\mathbin{\Vert} C_{33}^{-}\}}{(-n_{y},n_{z},-n_{x})}{A}{B}{(-P_{2},P_{1},-P_{3})}{(-M_{2},M_{1},-M_{3})}
  \MOOJointRow{\{E\mathbin{\Vert} C_{32}^{-}\}}{(n_{y},-n_{z},-n_{x})}{A}{B}{(P_{2},-P_{1},-P_{3})}{(M_{2},-M_{1},-M_{3})}
  \MOOJointRow{\{E\mathbin{\Vert} C_{34}^{-}\}}{(-n_{y},-n_{z},n_{x})}{A}{B}{(-P_{2},-P_{1},P_{3})}{(-M_{2},-M_{1},M_{3})}
  \MOOJointRow{\{\Theta\mathbin{\Vert} C_{2a}\}}{(n_{y},n_{x},-n_{z})}{A}{-B}{(P_{2},P_{3},-P_{1})}{(-M_{2},-M_{3},M_{1})}
  \MOOJointRow{\{\Theta\mathbin{\Vert} C_{2b}\}}{(-n_{y},-n_{x},-n_{z})}{A}{-B}{(-P_{2},-P_{3},-P_{1})}{(M_{2},M_{3},M_{1})}
  \MOOJointRow{\{\Theta\mathbin{\Vert} C_{4z}^{-}\}}{(n_{y},-n_{x},n_{z})}{A}{-B}{(P_{2},-P_{3},P_{1})}{(-M_{2},M_{3},-M_{1})}
  \MOOJointRow{\{\Theta\mathbin{\Vert} C_{4z}^{+}\}}{(-n_{y},n_{x},n_{z})}{A}{-B}{(-P_{2},P_{3},P_{1})}{(M_{2},-M_{3},-M_{1})}
  \MOOJointRow{\{\Theta\mathbin{\Vert} C_{4x}^{-}\}}{(n_{x},n_{z},-n_{y})}{A}{-B}{(P_{3},P_{1},-P_{2})}{(-M_{3},-M_{1},M_{2})}
  \MOOJointRow{\{\Theta\mathbin{\Vert} C_{2d}\}}{(-n_{x},n_{z},n_{y})}{A}{-B}{(-P_{3},P_{1},P_{2})}{(M_{3},-M_{1},-M_{2})}
  \MOOJointRow{\{\Theta\mathbin{\Vert} C_{2f}\}}{(-n_{x},-n_{z},-n_{y})}{A}{-B}{(-P_{3},-P_{1},-P_{2})}{(M_{3},M_{1},M_{2})}
  \MOOJointRow{\{\Theta\mathbin{\Vert} C_{4x}^{+}\}}{(n_{x},-n_{z},n_{y})}{A}{-B}{(P_{3},-P_{1},P_{2})}{(-M_{3},M_{1},-M_{2})}
  \MOOJointRow{\{\Theta\mathbin{\Vert} C_{4y}^{+}\}}{(n_{z},n_{y},-n_{x})}{A}{-B}{(P_{1},P_{2},-P_{3})}{(-M_{1},-M_{2},M_{3})}
  \MOOJointRow{\{\Theta\mathbin{\Vert} C_{2c}\}}{(n_{z},-n_{y},n_{x})}{A}{-B}{(P_{1},-P_{2},P_{3})}{(-M_{1},M_{2},-M_{3})}
  \MOOJointRow{\{\Theta\mathbin{\Vert} C_{4y}^{-}\}}{(-n_{z},n_{y},n_{x})}{A}{-B}{(-P_{1},P_{2},P_{3})}{(M_{1},-M_{2},-M_{3})}
  \MOOJointRow{\{\Theta\mathbin{\Vert} C_{2e}\}}{(-n_{z},-n_{y},-n_{x})}{A}{-B}{(-P_{1},-P_{2},-P_{3})}{(M_{1},M_{2},M_{3})}
  \MOOJointRow{\{C_{2\perp}\Theta\mathbin{\Vert} E\}}{(-n_{x},-n_{y},-n_{z})}{A}{-B}{(P_{3},P_{2},P_{1})}{(-M_{3},-M_{2},-M_{1})}
  \MOOJointRow{\{C_{2\perp}\Theta\mathbin{\Vert} C_{2z}\}}{(n_{x},n_{y},-n_{z})}{A}{-B}{(-P_{3},-P_{2},P_{1})}{(M_{3},M_{2},-M_{1})}
  \MOOJointRow{\{C_{2\perp}\Theta\mathbin{\Vert} C_{2y}\}}{(n_{x},-n_{y},n_{z})}{A}{-B}{(-P_{3},P_{2},-P_{1})}{(M_{3},-M_{2},M_{1})}
  \MOOJointRow{\{C_{2\perp}\Theta\mathbin{\Vert} C_{2x}\}}{(-n_{x},n_{y},n_{z})}{A}{-B}{(P_{3},-P_{2},-P_{1})}{(-M_{3},M_{2},M_{1})}
  \MOOJointRow{\{C_{2\perp}\Theta\mathbin{\Vert} C_{31}^{+}\}}{(-n_{z},-n_{x},-n_{y})}{A}{-B}{(P_{1},P_{3},P_{2})}{(-M_{1},-M_{3},-M_{2})}
  \MOOJointRow{\{C_{2\perp}\Theta\mathbin{\Vert} C_{34}^{+}\}}{(-n_{z},n_{x},n_{y})}{A}{-B}{(P_{1},-P_{3},-P_{2})}{(-M_{1},M_{3},M_{2})}
  \MOOJointRow{\{C_{2\perp}\Theta\mathbin{\Vert} C_{33}^{+}\}}{(n_{z},n_{x},-n_{y})}{A}{-B}{(-P_{1},-P_{3},P_{2})}{(M_{1},M_{3},-M_{2})}
  \MOOJointRow{\{C_{2\perp}\Theta\mathbin{\Vert} C_{32}^{+}\}}{(n_{z},-n_{x},n_{y})}{A}{-B}{(-P_{1},P_{3},-P_{2})}{(M_{1},-M_{3},M_{2})}
  \MOOJointRow{\{C_{2\perp}\Theta\mathbin{\Vert} C_{31}^{-}\}}{(-n_{y},-n_{z},-n_{x})}{A}{-B}{(P_{2},P_{1},P_{3})}{(-M_{2},-M_{1},-M_{3})}
  \MOOJointRow{\{C_{2\perp}\Theta\mathbin{\Vert} C_{33}^{-}\}}{(n_{y},-n_{z},n_{x})}{A}{-B}{(-P_{2},P_{1},-P_{3})}{(M_{2},-M_{1},M_{3})}
  \MOOJointRow{\{C_{2\perp}\Theta\mathbin{\Vert} C_{32}^{-}\}}{(-n_{y},n_{z},n_{x})}{A}{-B}{(P_{2},-P_{1},-P_{3})}{(-M_{2},M_{1},M_{3})}
  \MOOJointRow{\{C_{2\perp}\Theta\mathbin{\Vert} C_{34}^{-}\}}{(n_{y},n_{z},-n_{x})}{A}{-B}{(-P_{2},-P_{1},P_{3})}{(M_{2},M_{1},-M_{3})}
  \MOOJointRow{\{C_{2\perp}\mathbin{\Vert} C_{2a}\}}{(-n_{y},-n_{x},n_{z})}{A}{B}{(P_{2},P_{3},-P_{1})}{(M_{2},M_{3},-M_{1})}
  \MOOJointRow{\{C_{2\perp}\mathbin{\Vert} C_{2b}\}}{(n_{y},n_{x},n_{z})}{A}{B}{(-P_{2},-P_{3},-P_{1})}{(-M_{2},-M_{3},-M_{1})}
  \MOOJointRow{\{C_{2\perp}\mathbin{\Vert} C_{4z}^{-}\}}{(-n_{y},n_{x},-n_{z})}{A}{B}{(P_{2},-P_{3},P_{1})}{(M_{2},-M_{3},M_{1})}
  \MOOJointRow{\{C_{2\perp}\mathbin{\Vert} C_{4z}^{+}\}}{(n_{y},-n_{x},-n_{z})}{A}{B}{(-P_{2},P_{3},P_{1})}{(-M_{2},M_{3},M_{1})}
  \MOOJointRow{\{C_{2\perp}\mathbin{\Vert} C_{4x}^{-}\}}{(-n_{x},-n_{z},n_{y})}{A}{B}{(P_{3},P_{1},-P_{2})}{(M_{3},M_{1},-M_{2})}
  \MOOJointRow{\{C_{2\perp}\mathbin{\Vert} C_{2d}\}}{(n_{x},-n_{z},-n_{y})}{A}{B}{(-P_{3},P_{1},P_{2})}{(-M_{3},M_{1},M_{2})}
  \MOOJointRow{\{C_{2\perp}\mathbin{\Vert} C_{2f}\}}{(n_{x},n_{z},n_{y})}{A}{B}{(-P_{3},-P_{1},-P_{2})}{(-M_{3},-M_{1},-M_{2})}
  \MOOJointRow{\{C_{2\perp}\mathbin{\Vert} C_{4x}^{+}\}}{(-n_{x},n_{z},-n_{y})}{A}{B}{(P_{3},-P_{1},P_{2})}{(M_{3},-M_{1},M_{2})}
  \MOOJointRow{\{C_{2\perp}\mathbin{\Vert} C_{4y}^{+}\}}{(-n_{z},-n_{y},n_{x})}{A}{B}{(P_{1},P_{2},-P_{3})}{(M_{1},M_{2},-M_{3})}
  \MOOJointRow{\{C_{2\perp}\mathbin{\Vert} C_{2c}\}}{(-n_{z},n_{y},-n_{x})}{A}{B}{(P_{1},-P_{2},P_{3})}{(M_{1},-M_{2},M_{3})}
  \MOOJointRow{\{C_{2\perp}\mathbin{\Vert} C_{4y}^{-}\}}{(n_{z},-n_{y},-n_{x})}{A}{B}{(-P_{1},P_{2},P_{3})}{(-M_{1},M_{2},M_{3})}
  \MOOJointRow{\{C_{2\perp}\mathbin{\Vert} C_{2e}\}}{(n_{z},n_{y},n_{x})}{A}{B}{(-P_{1},-P_{2},-P_{3})}{(-M_{1},-M_{2},-M_{3})}
}
\MOOJointEndTable

\MOOJointTable{Wyckoff MOOs and tensorial forms for \mbox{\texttt{207.2.1.1.L}}, \mbox{\texttt{208.2.1.1.L}}, \mbox{\texttt{211.2.1.1.L}}, \mbox{\texttt{211.2.1.2.L}}, \mbox{\texttt{214.2.1.1.L}}, \mbox{\texttt{214.2.1.2.L}}}{tab:magnetic-orientation-166,tab:moo-responses-166}
\MOOJointClass{6}{a}{\(G_{a}=\bigl\{\)\(\{E\mathbin{\Vert} E\}\),\allowbreak{} \(\{E\mathbin{\Vert} C_{2y}\}\),\allowbreak{} \(\{E\mathbin{\Vert} C_{4y}^{+}\}\),\allowbreak{} \(\{E\mathbin{\Vert} C_{4y}^{-}\}\),\allowbreak{} \(\{\Theta\mathbin{\Vert} E\}\),\allowbreak{} \(\{\Theta\mathbin{\Vert} C_{2y}\}\),\allowbreak{} \(\{\Theta\mathbin{\Vert} C_{4y}^{+}\}\),\allowbreak{} \(\{\Theta\mathbin{\Vert} C_{4y}^{-}\}\),\allowbreak{} \(\{C_{2\perp}\Theta\mathbin{\Vert} C_{2z}\}\),\allowbreak{} \(\{C_{2\perp}\Theta\mathbin{\Vert} C_{2x}\}\),\allowbreak{} \(\{C_{2\perp}\Theta\mathbin{\Vert} C_{2c}\}\),\allowbreak{} \(\{C_{2\perp}\Theta\mathbin{\Vert} C_{2e}\}\),\allowbreak{} \(\{C_{2\perp}\mathbin{\Vert} C_{2z}\}\),\allowbreak{} \(\{C_{2\perp}\mathbin{\Vert} C_{2x}\}\),\allowbreak{} \(\{C_{2\perp}\mathbin{\Vert} C_{2c}\}\),\allowbreak{} \(\{C_{2\perp}\mathbin{\Vert} C_{2e}\}\)\(\bigr\}\)}{
  \MOOJointRow{\{E\mathbin{\Vert} E\}}{(0,1,0)}{A}{0}{(0,0,0)}{(0,0,0)}
  \MOOJointRow{\{E\mathbin{\Vert} C_{2z}\}}{(0,-1,0)}{A}{0}{(0,0,0)}{(0,0,0)}
  \MOOJointRow{\{E\mathbin{\Vert} C_{31}^{+}\}}{(0,0,1)}{A}{0}{(0,0,0)}{(0,0,0)}
  \MOOJointRow{\{E\mathbin{\Vert} C_{34}^{+}\}}{(0,0,-1)}{A}{0}{(0,0,0)}{(0,0,0)}
  \MOOJointRow{\{E\mathbin{\Vert} C_{31}^{-}\}}{(1,0,0)}{A}{0}{(0,0,0)}{(0,0,0)}
  \MOOJointRow{\{E\mathbin{\Vert} C_{33}^{-}\}}{(-1,0,0)}{A}{0}{(0,0,0)}{(0,0,0)}
}
\MOOJointClass{8}{b}{\(G_{b}=\bigl\{\)\(\{E\mathbin{\Vert} E\}\),\allowbreak{} \(\{E\mathbin{\Vert} C_{34}^{+}\}\),\allowbreak{} \(\{E\mathbin{\Vert} C_{34}^{-}\}\),\allowbreak{} \(\{\Theta\mathbin{\Vert} E\}\),\allowbreak{} \(\{\Theta\mathbin{\Vert} C_{34}^{+}\}\),\allowbreak{} \(\{\Theta\mathbin{\Vert} C_{34}^{-}\}\),\allowbreak{} \(\{C_{2\perp}\Theta\mathbin{\Vert} C_{2a}\}\),\allowbreak{} \(\{C_{2\perp}\Theta\mathbin{\Vert} C_{2d}\}\),\allowbreak{} \(\{C_{2\perp}\Theta\mathbin{\Vert} C_{2e}\}\),\allowbreak{} \(\{C_{2\perp}\mathbin{\Vert} C_{2a}\}\),\allowbreak{} \(\{C_{2\perp}\mathbin{\Vert} C_{2d}\}\),\allowbreak{} \(\{C_{2\perp}\mathbin{\Vert} C_{2e}\}\)\(\bigr\}\)}{
  \MOOJointRow{\{E\mathbin{\Vert} E\}}{(1,-1,1)}{A}{0}{(0,0,0)}{(0,0,0)}
  \MOOJointRow{\{E\mathbin{\Vert} C_{2z}\}}{(-1,1,1)}{A}{0}{(0,0,0)}{(0,0,0)}
  \MOOJointRow{\{E\mathbin{\Vert} C_{2y}\}}{(-1,-1,-1)}{A}{0}{(0,0,0)}{(0,0,0)}
  \MOOJointRow{\{E\mathbin{\Vert} C_{2x}\}}{(1,1,-1)}{A}{0}{(0,0,0)}{(0,0,0)}
  \MOOJointRow{\{E\mathbin{\Vert} C_{2a}\}}{(-1,1,-1)}{A}{0}{(0,0,0)}{(0,0,0)}
  \MOOJointRow{\{E\mathbin{\Vert} C_{2b}\}}{(1,-1,-1)}{A}{0}{(0,0,0)}{(0,0,0)}
  \MOOJointRow{\{E\mathbin{\Vert} C_{4z}^{-}\}}{(-1,-1,1)}{A}{0}{(0,0,0)}{(0,0,0)}
  \MOOJointRow{\{E\mathbin{\Vert} C_{4z}^{+}\}}{(1,1,1)}{A}{0}{(0,0,0)}{(0,0,0)}
}
\MOOJointClass{12}{c}{\(G_{c}=\bigl\{\)\(\{E\mathbin{\Vert} E\}\),\allowbreak{} \(\{E\mathbin{\Vert} C_{2c}\}\),\allowbreak{} \(\{\Theta\mathbin{\Vert} E\}\),\allowbreak{} \(\{\Theta\mathbin{\Vert} C_{2c}\}\),\allowbreak{} \(\{C_{2\perp}\Theta\mathbin{\Vert} C_{2y}\}\),\allowbreak{} \(\{C_{2\perp}\Theta\mathbin{\Vert} C_{2e}\}\),\allowbreak{} \(\{C_{2\perp}\mathbin{\Vert} C_{2y}\}\),\allowbreak{} \(\{C_{2\perp}\mathbin{\Vert} C_{2e}\}\)\(\bigr\}\)}{
  \MOOJointRow{\{E\mathbin{\Vert} E\}}{(1,0,1)}{A}{0}{(0,0,0)}{(0,0,0)}
  \MOOJointRow{\{E\mathbin{\Vert} C_{2z}\}}{(-1,0,1)}{A}{0}{(0,0,0)}{(0,0,0)}
  \MOOJointRow{\{E\mathbin{\Vert} C_{2y}\}}{(-1,0,-1)}{A}{0}{(0,0,0)}{(0,0,0)}
  \MOOJointRow{\{E\mathbin{\Vert} C_{2x}\}}{(1,0,-1)}{A}{0}{(0,0,0)}{(0,0,0)}
  \MOOJointRow{\{E\mathbin{\Vert} C_{31}^{+}\}}{(1,1,0)}{A}{0}{(0,0,0)}{(0,0,0)}
  \MOOJointRow{\{E\mathbin{\Vert} C_{34}^{+}\}}{(1,-1,0)}{A}{0}{(0,0,0)}{(0,0,0)}
  \MOOJointRow{\{E\mathbin{\Vert} C_{33}^{+}\}}{(-1,-1,0)}{A}{0}{(0,0,0)}{(0,0,0)}
  \MOOJointRow{\{E\mathbin{\Vert} C_{32}^{+}\}}{(-1,1,0)}{A}{0}{(0,0,0)}{(0,0,0)}
  \MOOJointRow{\{E\mathbin{\Vert} C_{31}^{-}\}}{(0,1,1)}{A}{0}{(0,0,0)}{(0,0,0)}
  \MOOJointRow{\{E\mathbin{\Vert} C_{33}^{-}\}}{(0,1,-1)}{A}{0}{(0,0,0)}{(0,0,0)}
  \MOOJointRow{\{E\mathbin{\Vert} C_{32}^{-}\}}{(0,-1,-1)}{A}{0}{(0,0,0)}{(0,0,0)}
  \MOOJointRow{\{E\mathbin{\Vert} C_{34}^{-}\}}{(0,-1,1)}{A}{0}{(0,0,0)}{(0,0,0)}
}
\MOOJointClass{24}{d}{\(G_{d}=\bigl\{\)\(\{E\mathbin{\Vert} E\}\),\allowbreak{} \(\{\Theta\mathbin{\Vert} E\}\),\allowbreak{} \(\{C_{2\perp}\Theta\mathbin{\Vert} C_{2y}\}\),\allowbreak{} \(\{C_{2\perp}\mathbin{\Vert} C_{2y}\}\)\(\bigr\}\)}{
  \MOOJointRow{\{E\mathbin{\Vert} E\}}{(n_{x},0,n_{z})}{A}{0}{(0,P_{1},0)}{(0,0,0)}
  \MOOJointRow{\{E\mathbin{\Vert} C_{2z}\}}{(-n_{x},0,n_{z})}{A}{0}{(0,-P_{1},0)}{(0,0,0)}
  \MOOJointRow{\{E\mathbin{\Vert} C_{2y}\}}{(-n_{x},0,-n_{z})}{A}{0}{(0,P_{1},0)}{(0,0,0)}
  \MOOJointRow{\{E\mathbin{\Vert} C_{2x}\}}{(n_{x},0,-n_{z})}{A}{0}{(0,-P_{1},0)}{(0,0,0)}
  \MOOJointRow{\{E\mathbin{\Vert} C_{31}^{+}\}}{(n_{z},n_{x},0)}{A}{0}{(0,0,P_{1})}{(0,0,0)}
  \MOOJointRow{\{E\mathbin{\Vert} C_{34}^{+}\}}{(n_{z},-n_{x},0)}{A}{0}{(0,0,-P_{1})}{(0,0,0)}
  \MOOJointRow{\{E\mathbin{\Vert} C_{33}^{+}\}}{(-n_{z},-n_{x},0)}{A}{0}{(0,0,P_{1})}{(0,0,0)}
  \MOOJointRow{\{E\mathbin{\Vert} C_{32}^{+}\}}{(-n_{z},n_{x},0)}{A}{0}{(0,0,-P_{1})}{(0,0,0)}
  \MOOJointRow{\{E\mathbin{\Vert} C_{31}^{-}\}}{(0,n_{z},n_{x})}{A}{0}{(P_{1},0,0)}{(0,0,0)}
  \MOOJointRow{\{E\mathbin{\Vert} C_{33}^{-}\}}{(0,n_{z},-n_{x})}{A}{0}{(-P_{1},0,0)}{(0,0,0)}
  \MOOJointRow{\{E\mathbin{\Vert} C_{32}^{-}\}}{(0,-n_{z},-n_{x})}{A}{0}{(P_{1},0,0)}{(0,0,0)}
  \MOOJointRow{\{E\mathbin{\Vert} C_{34}^{-}\}}{(0,-n_{z},n_{x})}{A}{0}{(-P_{1},0,0)}{(0,0,0)}
  \MOOJointRow{\{E\mathbin{\Vert} C_{2a}\}}{(0,n_{x},-n_{z})}{A}{0}{(P_{1},0,0)}{(0,0,0)}
  \MOOJointRow{\{E\mathbin{\Vert} C_{2b}\}}{(0,-n_{x},-n_{z})}{A}{0}{(-P_{1},0,0)}{(0,0,0)}
  \MOOJointRow{\{E\mathbin{\Vert} C_{4z}^{-}\}}{(0,-n_{x},n_{z})}{A}{0}{(P_{1},0,0)}{(0,0,0)}
  \MOOJointRow{\{E\mathbin{\Vert} C_{4z}^{+}\}}{(0,n_{x},n_{z})}{A}{0}{(-P_{1},0,0)}{(0,0,0)}
  \MOOJointRow{\{E\mathbin{\Vert} C_{4x}^{-}\}}{(n_{x},n_{z},0)}{A}{0}{(0,0,-P_{1})}{(0,0,0)}
  \MOOJointRow{\{E\mathbin{\Vert} C_{2d}\}}{(-n_{x},n_{z},0)}{A}{0}{(0,0,P_{1})}{(0,0,0)}
  \MOOJointRow{\{E\mathbin{\Vert} C_{2f}\}}{(-n_{x},-n_{z},0)}{A}{0}{(0,0,-P_{1})}{(0,0,0)}
  \MOOJointRow{\{E\mathbin{\Vert} C_{4x}^{+}\}}{(n_{x},-n_{z},0)}{A}{0}{(0,0,P_{1})}{(0,0,0)}
  \MOOJointRow{\{E\mathbin{\Vert} C_{4y}^{+}\}}{(n_{z},0,-n_{x})}{A}{0}{(0,P_{1},0)}{(0,0,0)}
  \MOOJointRow{\{E\mathbin{\Vert} C_{2c}\}}{(n_{z},0,n_{x})}{A}{0}{(0,-P_{1},0)}{(0,0,0)}
  \MOOJointRow{\{E\mathbin{\Vert} C_{4y}^{-}\}}{(-n_{z},0,n_{x})}{A}{0}{(0,P_{1},0)}{(0,0,0)}
  \MOOJointRow{\{E\mathbin{\Vert} C_{2e}\}}{(-n_{z},0,-n_{x})}{A}{0}{(0,-P_{1},0)}{(0,0,0)}
}
\MOOJointClass{24}{e}{\(G_{e}=\bigl\{\)\(\{E\mathbin{\Vert} E\}\),\allowbreak{} \(\{\Theta\mathbin{\Vert} E\}\),\allowbreak{} \(\{C_{2\perp}\Theta\mathbin{\Vert} C_{2c}\}\),\allowbreak{} \(\{C_{2\perp}\mathbin{\Vert} C_{2c}\}\)\(\bigr\}\)}{
  \MOOJointRow{\{E\mathbin{\Vert} E\}}{(n_{x},n_{y},-n_{x})}{A}{0}{(P_{1},0,P_{1})}{(0,0,0)}
  \MOOJointRow{\{E\mathbin{\Vert} C_{2z}\}}{(-n_{x},-n_{y},-n_{x})}{A}{0}{(-P_{1},0,P_{1})}{(0,0,0)}
  \MOOJointRow{\{E\mathbin{\Vert} C_{2y}\}}{(-n_{x},n_{y},n_{x})}{A}{0}{(-P_{1},0,-P_{1})}{(0,0,0)}
  \MOOJointRow{\{E\mathbin{\Vert} C_{2x}\}}{(n_{x},-n_{y},n_{x})}{A}{0}{(P_{1},0,-P_{1})}{(0,0,0)}
  \MOOJointRow{\{E\mathbin{\Vert} C_{31}^{+}\}}{(-n_{x},n_{x},n_{y})}{A}{0}{(P_{1},P_{1},0)}{(0,0,0)}
  \MOOJointRow{\{E\mathbin{\Vert} C_{34}^{+}\}}{(-n_{x},-n_{x},-n_{y})}{A}{0}{(P_{1},-P_{1},0)}{(0,0,0)}
  \MOOJointRow{\{E\mathbin{\Vert} C_{33}^{+}\}}{(n_{x},-n_{x},n_{y})}{A}{0}{(-P_{1},-P_{1},0)}{(0,0,0)}
  \MOOJointRow{\{E\mathbin{\Vert} C_{32}^{+}\}}{(n_{x},n_{x},-n_{y})}{A}{0}{(-P_{1},P_{1},0)}{(0,0,0)}
  \MOOJointRow{\{E\mathbin{\Vert} C_{31}^{-}\}}{(n_{y},-n_{x},n_{x})}{A}{0}{(0,P_{1},P_{1})}{(0,0,0)}
  \MOOJointRow{\{E\mathbin{\Vert} C_{33}^{-}\}}{(-n_{y},-n_{x},-n_{x})}{A}{0}{(0,P_{1},-P_{1})}{(0,0,0)}
  \MOOJointRow{\{E\mathbin{\Vert} C_{32}^{-}\}}{(n_{y},n_{x},-n_{x})}{A}{0}{(0,-P_{1},-P_{1})}{(0,0,0)}
  \MOOJointRow{\{E\mathbin{\Vert} C_{34}^{-}\}}{(-n_{y},n_{x},n_{x})}{A}{0}{(0,-P_{1},P_{1})}{(0,0,0)}
  \MOOJointRow{\{E\mathbin{\Vert} C_{2a}\}}{(n_{y},n_{x},n_{x})}{A}{0}{(0,P_{1},-P_{1})}{(0,0,0)}
  \MOOJointRow{\{E\mathbin{\Vert} C_{2b}\}}{(-n_{y},-n_{x},n_{x})}{A}{0}{(0,-P_{1},-P_{1})}{(0,0,0)}
  \MOOJointRow{\{E\mathbin{\Vert} C_{4z}^{-}\}}{(n_{y},-n_{x},-n_{x})}{A}{0}{(0,-P_{1},P_{1})}{(0,0,0)}
  \MOOJointRow{\{E\mathbin{\Vert} C_{4z}^{+}\}}{(-n_{y},n_{x},-n_{x})}{A}{0}{(0,P_{1},P_{1})}{(0,0,0)}
  \MOOJointRow{\{E\mathbin{\Vert} C_{4x}^{-}\}}{(n_{x},-n_{x},-n_{y})}{A}{0}{(P_{1},P_{1},0)}{(0,0,0)}
  \MOOJointRow{\{E\mathbin{\Vert} C_{2d}\}}{(-n_{x},-n_{x},n_{y})}{A}{0}{(-P_{1},P_{1},0)}{(0,0,0)}
  \MOOJointRow{\{E\mathbin{\Vert} C_{2f}\}}{(-n_{x},n_{x},-n_{y})}{A}{0}{(-P_{1},-P_{1},0)}{(0,0,0)}
  \MOOJointRow{\{E\mathbin{\Vert} C_{4x}^{+}\}}{(n_{x},n_{x},n_{y})}{A}{0}{(P_{1},-P_{1},0)}{(0,0,0)}
  \MOOJointRow{\{E\mathbin{\Vert} C_{4y}^{+}\}}{(-n_{x},n_{y},-n_{x})}{A}{0}{(P_{1},0,-P_{1})}{(0,0,0)}
  \MOOJointRow{\{E\mathbin{\Vert} C_{2c}\}}{(-n_{x},-n_{y},n_{x})}{A}{0}{(P_{1},0,P_{1})}{(0,0,0)}
  \MOOJointRow{\{E\mathbin{\Vert} C_{4y}^{-}\}}{(n_{x},n_{y},n_{x})}{A}{0}{(-P_{1},0,P_{1})}{(0,0,0)}
  \MOOJointRow{\{E\mathbin{\Vert} C_{2e}\}}{(n_{x},-n_{y},-n_{x})}{A}{0}{(-P_{1},0,-P_{1})}{(0,0,0)}
}
\MOOJointClass{48}{f}{\(G_{f}=\bigl\{\)\(\{E\mathbin{\Vert} E\}\),\allowbreak{} \(\{\Theta\mathbin{\Vert} E\}\)\(\bigr\}\)}{
  \MOOJointRow{\{E\mathbin{\Vert} E\}}{(n_{x},n_{y},n_{z})}{A}{0}{(P_{3},P_{2},P_{1})}{(0,0,0)}
  \MOOJointRow{\{E\mathbin{\Vert} C_{2z}\}}{(-n_{x},-n_{y},n_{z})}{A}{0}{(-P_{3},-P_{2},P_{1})}{(0,0,0)}
  \MOOJointRow{\{E\mathbin{\Vert} C_{2y}\}}{(-n_{x},n_{y},-n_{z})}{A}{0}{(-P_{3},P_{2},-P_{1})}{(0,0,0)}
  \MOOJointRow{\{E\mathbin{\Vert} C_{2x}\}}{(n_{x},-n_{y},-n_{z})}{A}{0}{(P_{3},-P_{2},-P_{1})}{(0,0,0)}
  \MOOJointRow{\{E\mathbin{\Vert} C_{31}^{+}\}}{(n_{z},n_{x},n_{y})}{A}{0}{(P_{1},P_{3},P_{2})}{(0,0,0)}
  \MOOJointRow{\{E\mathbin{\Vert} C_{34}^{+}\}}{(n_{z},-n_{x},-n_{y})}{A}{0}{(P_{1},-P_{3},-P_{2})}{(0,0,0)}
  \MOOJointRow{\{E\mathbin{\Vert} C_{33}^{+}\}}{(-n_{z},-n_{x},n_{y})}{A}{0}{(-P_{1},-P_{3},P_{2})}{(0,0,0)}
  \MOOJointRow{\{E\mathbin{\Vert} C_{32}^{+}\}}{(-n_{z},n_{x},-n_{y})}{A}{0}{(-P_{1},P_{3},-P_{2})}{(0,0,0)}
  \MOOJointRow{\{E\mathbin{\Vert} C_{31}^{-}\}}{(n_{y},n_{z},n_{x})}{A}{0}{(P_{2},P_{1},P_{3})}{(0,0,0)}
  \MOOJointRow{\{E\mathbin{\Vert} C_{33}^{-}\}}{(-n_{y},n_{z},-n_{x})}{A}{0}{(-P_{2},P_{1},-P_{3})}{(0,0,0)}
  \MOOJointRow{\{E\mathbin{\Vert} C_{32}^{-}\}}{(n_{y},-n_{z},-n_{x})}{A}{0}{(P_{2},-P_{1},-P_{3})}{(0,0,0)}
  \MOOJointRow{\{E\mathbin{\Vert} C_{34}^{-}\}}{(-n_{y},-n_{z},n_{x})}{A}{0}{(-P_{2},-P_{1},P_{3})}{(0,0,0)}
  \MOOJointRow{\{E\mathbin{\Vert} C_{2a}\}}{(n_{y},n_{x},-n_{z})}{A}{0}{(P_{2},P_{3},-P_{1})}{(0,0,0)}
  \MOOJointRow{\{E\mathbin{\Vert} C_{2b}\}}{(-n_{y},-n_{x},-n_{z})}{A}{0}{(-P_{2},-P_{3},-P_{1})}{(0,0,0)}
  \MOOJointRow{\{E\mathbin{\Vert} C_{4z}^{-}\}}{(n_{y},-n_{x},n_{z})}{A}{0}{(P_{2},-P_{3},P_{1})}{(0,0,0)}
  \MOOJointRow{\{E\mathbin{\Vert} C_{4z}^{+}\}}{(-n_{y},n_{x},n_{z})}{A}{0}{(-P_{2},P_{3},P_{1})}{(0,0,0)}
  \MOOJointRow{\{E\mathbin{\Vert} C_{4x}^{-}\}}{(n_{x},n_{z},-n_{y})}{A}{0}{(P_{3},P_{1},-P_{2})}{(0,0,0)}
  \MOOJointRow{\{E\mathbin{\Vert} C_{2d}\}}{(-n_{x},n_{z},n_{y})}{A}{0}{(-P_{3},P_{1},P_{2})}{(0,0,0)}
  \MOOJointRow{\{E\mathbin{\Vert} C_{2f}\}}{(-n_{x},-n_{z},-n_{y})}{A}{0}{(-P_{3},-P_{1},-P_{2})}{(0,0,0)}
  \MOOJointRow{\{E\mathbin{\Vert} C_{4x}^{+}\}}{(n_{x},-n_{z},n_{y})}{A}{0}{(P_{3},-P_{1},P_{2})}{(0,0,0)}
  \MOOJointRow{\{E\mathbin{\Vert} C_{4y}^{+}\}}{(n_{z},n_{y},-n_{x})}{A}{0}{(P_{1},P_{2},-P_{3})}{(0,0,0)}
  \MOOJointRow{\{E\mathbin{\Vert} C_{2c}\}}{(n_{z},-n_{y},n_{x})}{A}{0}{(P_{1},-P_{2},P_{3})}{(0,0,0)}
  \MOOJointRow{\{E\mathbin{\Vert} C_{4y}^{-}\}}{(-n_{z},n_{y},n_{x})}{A}{0}{(-P_{1},P_{2},P_{3})}{(0,0,0)}
  \MOOJointRow{\{E\mathbin{\Vert} C_{2e}\}}{(-n_{z},-n_{y},-n_{x})}{A}{0}{(-P_{1},-P_{2},-P_{3})}{(0,0,0)}
  \MOOJointRow{\{C_{2\perp}\Theta\mathbin{\Vert} E\}}{(-n_{x},-n_{y},-n_{z})}{A}{0}{(P_{3},P_{2},P_{1})}{(0,0,0)}
  \MOOJointRow{\{C_{2\perp}\Theta\mathbin{\Vert} C_{2z}\}}{(n_{x},n_{y},-n_{z})}{A}{0}{(-P_{3},-P_{2},P_{1})}{(0,0,0)}
  \MOOJointRow{\{C_{2\perp}\Theta\mathbin{\Vert} C_{2y}\}}{(n_{x},-n_{y},n_{z})}{A}{0}{(-P_{3},P_{2},-P_{1})}{(0,0,0)}
  \MOOJointRow{\{C_{2\perp}\Theta\mathbin{\Vert} C_{2x}\}}{(-n_{x},n_{y},n_{z})}{A}{0}{(P_{3},-P_{2},-P_{1})}{(0,0,0)}
  \MOOJointRow{\{C_{2\perp}\Theta\mathbin{\Vert} C_{31}^{+}\}}{(-n_{z},-n_{x},-n_{y})}{A}{0}{(P_{1},P_{3},P_{2})}{(0,0,0)}
  \MOOJointRow{\{C_{2\perp}\Theta\mathbin{\Vert} C_{34}^{+}\}}{(-n_{z},n_{x},n_{y})}{A}{0}{(P_{1},-P_{3},-P_{2})}{(0,0,0)}
  \MOOJointRow{\{C_{2\perp}\Theta\mathbin{\Vert} C_{33}^{+}\}}{(n_{z},n_{x},-n_{y})}{A}{0}{(-P_{1},-P_{3},P_{2})}{(0,0,0)}
  \MOOJointRow{\{C_{2\perp}\Theta\mathbin{\Vert} C_{32}^{+}\}}{(n_{z},-n_{x},n_{y})}{A}{0}{(-P_{1},P_{3},-P_{2})}{(0,0,0)}
  \MOOJointRow{\{C_{2\perp}\Theta\mathbin{\Vert} C_{31}^{-}\}}{(-n_{y},-n_{z},-n_{x})}{A}{0}{(P_{2},P_{1},P_{3})}{(0,0,0)}
  \MOOJointRow{\{C_{2\perp}\Theta\mathbin{\Vert} C_{33}^{-}\}}{(n_{y},-n_{z},n_{x})}{A}{0}{(-P_{2},P_{1},-P_{3})}{(0,0,0)}
  \MOOJointRow{\{C_{2\perp}\Theta\mathbin{\Vert} C_{32}^{-}\}}{(-n_{y},n_{z},n_{x})}{A}{0}{(P_{2},-P_{1},-P_{3})}{(0,0,0)}
  \MOOJointRow{\{C_{2\perp}\Theta\mathbin{\Vert} C_{34}^{-}\}}{(n_{y},n_{z},-n_{x})}{A}{0}{(-P_{2},-P_{1},P_{3})}{(0,0,0)}
  \MOOJointRow{\{C_{2\perp}\Theta\mathbin{\Vert} C_{2a}\}}{(-n_{y},-n_{x},n_{z})}{A}{0}{(P_{2},P_{3},-P_{1})}{(0,0,0)}
  \MOOJointRow{\{C_{2\perp}\Theta\mathbin{\Vert} C_{2b}\}}{(n_{y},n_{x},n_{z})}{A}{0}{(-P_{2},-P_{3},-P_{1})}{(0,0,0)}
  \MOOJointRow{\{C_{2\perp}\Theta\mathbin{\Vert} C_{4z}^{-}\}}{(-n_{y},n_{x},-n_{z})}{A}{0}{(P_{2},-P_{3},P_{1})}{(0,0,0)}
  \MOOJointRow{\{C_{2\perp}\Theta\mathbin{\Vert} C_{4z}^{+}\}}{(n_{y},-n_{x},-n_{z})}{A}{0}{(-P_{2},P_{3},P_{1})}{(0,0,0)}
  \MOOJointRow{\{C_{2\perp}\Theta\mathbin{\Vert} C_{4x}^{-}\}}{(-n_{x},-n_{z},n_{y})}{A}{0}{(P_{3},P_{1},-P_{2})}{(0,0,0)}
  \MOOJointRow{\{C_{2\perp}\Theta\mathbin{\Vert} C_{2d}\}}{(n_{x},-n_{z},-n_{y})}{A}{0}{(-P_{3},P_{1},P_{2})}{(0,0,0)}
  \MOOJointRow{\{C_{2\perp}\Theta\mathbin{\Vert} C_{2f}\}}{(n_{x},n_{z},n_{y})}{A}{0}{(-P_{3},-P_{1},-P_{2})}{(0,0,0)}
  \MOOJointRow{\{C_{2\perp}\Theta\mathbin{\Vert} C_{4x}^{+}\}}{(-n_{x},n_{z},-n_{y})}{A}{0}{(P_{3},-P_{1},P_{2})}{(0,0,0)}
  \MOOJointRow{\{C_{2\perp}\Theta\mathbin{\Vert} C_{4y}^{+}\}}{(-n_{z},-n_{y},n_{x})}{A}{0}{(P_{1},P_{2},-P_{3})}{(0,0,0)}
  \MOOJointRow{\{C_{2\perp}\Theta\mathbin{\Vert} C_{2c}\}}{(-n_{z},n_{y},-n_{x})}{A}{0}{(P_{1},-P_{2},P_{3})}{(0,0,0)}
  \MOOJointRow{\{C_{2\perp}\Theta\mathbin{\Vert} C_{4y}^{-}\}}{(n_{z},-n_{y},-n_{x})}{A}{0}{(-P_{1},P_{2},P_{3})}{(0,0,0)}
  \MOOJointRow{\{C_{2\perp}\Theta\mathbin{\Vert} C_{2e}\}}{(n_{z},n_{y},n_{x})}{A}{0}{(-P_{1},-P_{2},-P_{3})}{(0,0,0)}
}
\MOOJointEndTable

\MOOJointTable{Wyckoff MOOs and tensorial forms for \mbox{\texttt{215.1.1.1.L}}, \mbox{\texttt{216.1.1.1.L}}, \mbox{\texttt{217.1.1.1.L}}, \mbox{\texttt{218.1.1.1.L}}, \mbox{\texttt{219.1.1.1.L}}, \mbox{\texttt{220.1.1.1.L}}}{tab:magnetic-orientation-167,tab:moo-responses-167}
\MOOJointClass{6}{a}{\(G_{a}=\bigl\{\)\(\{E\mathbin{\Vert} E\}\),\allowbreak{} \(\{E\mathbin{\Vert} C_{2y}\}\),\allowbreak{} \(\{E\mathbin{\Vert} S_{4y}^{+}\}\),\allowbreak{} \(\{E\mathbin{\Vert} S_{4y}^{-}\}\),\allowbreak{} \(\{C_{2\perp}\Theta\mathbin{\Vert} C_{2z}\}\),\allowbreak{} \(\{C_{2\perp}\Theta\mathbin{\Vert} C_{2x}\}\),\allowbreak{} \(\{C_{2\perp}\Theta\mathbin{\Vert} \sigma_{de}\}\),\allowbreak{} \(\{C_{2\perp}\Theta\mathbin{\Vert} \sigma_{dc}\}\)\(\bigr\}\)}{
  \MOOJointRow{\{E\mathbin{\Vert} E\}}{(0,1,0)}{0}{0}{(0,0,0)}{(0,M_{1},0)}
  \MOOJointRow{\{E\mathbin{\Vert} C_{2z}\}}{(0,-1,0)}{0}{0}{(0,0,0)}{(0,-M_{1},0)}
  \MOOJointRow{\{E\mathbin{\Vert} C_{31}^{+}\}}{(0,0,1)}{0}{0}{(0,0,0)}{(0,0,M_{1})}
  \MOOJointRow{\{E\mathbin{\Vert} C_{34}^{+}\}}{(0,0,-1)}{0}{0}{(0,0,0)}{(0,0,-M_{1})}
  \MOOJointRow{\{E\mathbin{\Vert} C_{31}^{-}\}}{(1,0,0)}{0}{0}{(0,0,0)}{(M_{1},0,0)}
  \MOOJointRow{\{E\mathbin{\Vert} C_{33}^{-}\}}{(-1,0,0)}{0}{0}{(0,0,0)}{(-M_{1},0,0)}
}
\MOOJointClass{8}{b}{\(G_{b}=\bigl\{\)\(\{E\mathbin{\Vert} E\}\),\allowbreak{} \(\{E\mathbin{\Vert} C_{31}^{+}\}\),\allowbreak{} \(\{E\mathbin{\Vert} C_{31}^{-}\}\),\allowbreak{} \(\{C_{2\perp}\Theta\mathbin{\Vert} \sigma_{db}\}\),\allowbreak{} \(\{C_{2\perp}\Theta\mathbin{\Vert} \sigma_{df}\}\),\allowbreak{} \(\{C_{2\perp}\Theta\mathbin{\Vert} \sigma_{de}\}\)\(\bigr\}\)}{
  \MOOJointRow{\{E\mathbin{\Vert} E\}}{(1,1,1)}{0}{B}{(P_{1},P_{1},P_{1})}{(M_{1},M_{1},M_{1})}
  \MOOJointRow{\{E\mathbin{\Vert} C_{2z}\}}{(-1,-1,1)}{0}{B}{(-P_{1},-P_{1},P_{1})}{(-M_{1},-M_{1},M_{1})}
  \MOOJointRow{\{E\mathbin{\Vert} C_{2y}\}}{(-1,1,-1)}{0}{B}{(-P_{1},P_{1},-P_{1})}{(-M_{1},M_{1},-M_{1})}
  \MOOJointRow{\{E\mathbin{\Vert} C_{2x}\}}{(1,-1,-1)}{0}{B}{(P_{1},-P_{1},-P_{1})}{(M_{1},-M_{1},-M_{1})}
  \MOOJointRow{\{E\mathbin{\Vert} \sigma_{db}\}}{(-1,-1,-1)}{0}{-B}{(P_{1},P_{1},P_{1})}{(-M_{1},-M_{1},-M_{1})}
  \MOOJointRow{\{E\mathbin{\Vert} \sigma_{da}\}}{(1,1,-1)}{0}{-B}{(-P_{1},-P_{1},P_{1})}{(M_{1},M_{1},-M_{1})}
  \MOOJointRow{\{E\mathbin{\Vert} S_{4z}^{-}\}}{(-1,1,1)}{0}{-B}{(P_{1},-P_{1},-P_{1})}{(-M_{1},M_{1},M_{1})}
  \MOOJointRow{\{E\mathbin{\Vert} S_{4z}^{+}\}}{(1,-1,1)}{0}{-B}{(-P_{1},P_{1},-P_{1})}{(M_{1},-M_{1},M_{1})}
}
\MOOJointClass{12}{c}{\(G_{c}=\bigl\{\)\(\{E\mathbin{\Vert} E\}\),\allowbreak{} \(\{E\mathbin{\Vert} \sigma_{dc}\}\),\allowbreak{} \(\{C_{2\perp}\Theta\mathbin{\Vert} C_{2y}\}\),\allowbreak{} \(\{C_{2\perp}\Theta\mathbin{\Vert} \sigma_{de}\}\)\(\bigr\}\)}{
  \MOOJointRow{\{E\mathbin{\Vert} E\}}{(1,0,1)}{0}{0}{(0,P_{1},0)}{(M_{1},0,M_{1})}
  \MOOJointRow{\{E\mathbin{\Vert} C_{2z}\}}{(-1,0,1)}{0}{0}{(0,-P_{1},0)}{(-M_{1},0,M_{1})}
  \MOOJointRow{\{E\mathbin{\Vert} C_{2y}\}}{(-1,0,-1)}{0}{0}{(0,P_{1},0)}{(-M_{1},0,-M_{1})}
  \MOOJointRow{\{E\mathbin{\Vert} C_{2x}\}}{(1,0,-1)}{0}{0}{(0,-P_{1},0)}{(M_{1},0,-M_{1})}
  \MOOJointRow{\{E\mathbin{\Vert} C_{31}^{+}\}}{(1,1,0)}{0}{0}{(0,0,P_{1})}{(M_{1},M_{1},0)}
  \MOOJointRow{\{E\mathbin{\Vert} C_{34}^{+}\}}{(1,-1,0)}{0}{0}{(0,0,-P_{1})}{(M_{1},-M_{1},0)}
  \MOOJointRow{\{E\mathbin{\Vert} C_{33}^{+}\}}{(-1,-1,0)}{0}{0}{(0,0,P_{1})}{(-M_{1},-M_{1},0)}
  \MOOJointRow{\{E\mathbin{\Vert} C_{32}^{+}\}}{(-1,1,0)}{0}{0}{(0,0,-P_{1})}{(-M_{1},M_{1},0)}
  \MOOJointRow{\{E\mathbin{\Vert} C_{31}^{-}\}}{(0,1,1)}{0}{0}{(P_{1},0,0)}{(0,M_{1},M_{1})}
  \MOOJointRow{\{E\mathbin{\Vert} C_{33}^{-}\}}{(0,1,-1)}{0}{0}{(-P_{1},0,0)}{(0,M_{1},-M_{1})}
  \MOOJointRow{\{E\mathbin{\Vert} C_{32}^{-}\}}{(0,-1,-1)}{0}{0}{(P_{1},0,0)}{(0,-M_{1},-M_{1})}
  \MOOJointRow{\{E\mathbin{\Vert} C_{34}^{-}\}}{(0,-1,1)}{0}{0}{(-P_{1},0,0)}{(0,-M_{1},M_{1})}
}
\MOOJointClass{24}{d}{\(G_{d}=\bigl\{\)\(\{E\mathbin{\Vert} E\}\),\allowbreak{} \(\{C_{2\perp}\Theta\mathbin{\Vert} C_{2y}\}\)\(\bigr\}\)}{
  \MOOJointRow{\{E\mathbin{\Vert} E\}}{(n_{x},0,n_{z})}{A}{0}{(0,P_{1},0)}{(M_{2},0,M_{1})}
  \MOOJointRow{\{E\mathbin{\Vert} C_{2z}\}}{(-n_{x},0,n_{z})}{A}{0}{(0,-P_{1},0)}{(-M_{2},0,M_{1})}
  \MOOJointRow{\{E\mathbin{\Vert} C_{2y}\}}{(-n_{x},0,-n_{z})}{A}{0}{(0,P_{1},0)}{(-M_{2},0,-M_{1})}
  \MOOJointRow{\{E\mathbin{\Vert} C_{2x}\}}{(n_{x},0,-n_{z})}{A}{0}{(0,-P_{1},0)}{(M_{2},0,-M_{1})}
  \MOOJointRow{\{E\mathbin{\Vert} C_{31}^{+}\}}{(n_{z},n_{x},0)}{A}{0}{(0,0,P_{1})}{(M_{1},M_{2},0)}
  \MOOJointRow{\{E\mathbin{\Vert} C_{34}^{+}\}}{(n_{z},-n_{x},0)}{A}{0}{(0,0,-P_{1})}{(M_{1},-M_{2},0)}
  \MOOJointRow{\{E\mathbin{\Vert} C_{33}^{+}\}}{(-n_{z},-n_{x},0)}{A}{0}{(0,0,P_{1})}{(-M_{1},-M_{2},0)}
  \MOOJointRow{\{E\mathbin{\Vert} C_{32}^{+}\}}{(-n_{z},n_{x},0)}{A}{0}{(0,0,-P_{1})}{(-M_{1},M_{2},0)}
  \MOOJointRow{\{E\mathbin{\Vert} C_{31}^{-}\}}{(0,n_{z},n_{x})}{A}{0}{(P_{1},0,0)}{(0,M_{1},M_{2})}
  \MOOJointRow{\{E\mathbin{\Vert} C_{33}^{-}\}}{(0,n_{z},-n_{x})}{A}{0}{(-P_{1},0,0)}{(0,M_{1},-M_{2})}
  \MOOJointRow{\{E\mathbin{\Vert} C_{32}^{-}\}}{(0,-n_{z},-n_{x})}{A}{0}{(P_{1},0,0)}{(0,-M_{1},-M_{2})}
  \MOOJointRow{\{E\mathbin{\Vert} C_{34}^{-}\}}{(0,-n_{z},n_{x})}{A}{0}{(-P_{1},0,0)}{(0,-M_{1},M_{2})}
  \MOOJointRow{\{E\mathbin{\Vert} \sigma_{db}\}}{(0,-n_{x},-n_{z})}{-A}{0}{(P_{1},0,0)}{(0,-M_{2},-M_{1})}
  \MOOJointRow{\{E\mathbin{\Vert} \sigma_{da}\}}{(0,n_{x},-n_{z})}{-A}{0}{(-P_{1},0,0)}{(0,M_{2},-M_{1})}
  \MOOJointRow{\{E\mathbin{\Vert} S_{4z}^{-}\}}{(0,n_{x},n_{z})}{-A}{0}{(P_{1},0,0)}{(0,M_{2},M_{1})}
  \MOOJointRow{\{E\mathbin{\Vert} S_{4z}^{+}\}}{(0,-n_{x},n_{z})}{-A}{0}{(-P_{1},0,0)}{(0,-M_{2},M_{1})}
  \MOOJointRow{\{E\mathbin{\Vert} \sigma_{df}\}}{(-n_{x},-n_{z},0)}{-A}{0}{(0,0,P_{1})}{(-M_{2},-M_{1},0)}
  \MOOJointRow{\{E\mathbin{\Vert} S_{4x}^{-}\}}{(n_{x},-n_{z},0)}{-A}{0}{(0,0,-P_{1})}{(M_{2},-M_{1},0)}
  \MOOJointRow{\{E\mathbin{\Vert} S_{4x}^{+}\}}{(n_{x},n_{z},0)}{-A}{0}{(0,0,P_{1})}{(M_{2},M_{1},0)}
  \MOOJointRow{\{E\mathbin{\Vert} \sigma_{dd}\}}{(-n_{x},n_{z},0)}{-A}{0}{(0,0,-P_{1})}{(-M_{2},M_{1},0)}
  \MOOJointRow{\{E\mathbin{\Vert} \sigma_{de}\}}{(-n_{z},0,-n_{x})}{-A}{0}{(0,P_{1},0)}{(-M_{1},0,-M_{2})}
  \MOOJointRow{\{E\mathbin{\Vert} S_{4y}^{+}\}}{(-n_{z},0,n_{x})}{-A}{0}{(0,-P_{1},0)}{(-M_{1},0,M_{2})}
  \MOOJointRow{\{E\mathbin{\Vert} \sigma_{dc}\}}{(n_{z},0,n_{x})}{-A}{0}{(0,P_{1},0)}{(M_{1},0,M_{2})}
  \MOOJointRow{\{E\mathbin{\Vert} S_{4y}^{-}\}}{(n_{z},0,-n_{x})}{-A}{0}{(0,-P_{1},0)}{(M_{1},0,-M_{2})}
}
\MOOJointClass{24}{e}{\(G_{e}=\bigl\{\)\(\{E\mathbin{\Vert} E\}\),\allowbreak{} \(\{C_{2\perp}\Theta\mathbin{\Vert} \sigma_{dc}\}\)\(\bigr\}\)}{
  \MOOJointRow{\{E\mathbin{\Vert} E\}}{(n_{x},n_{y},-n_{x})}{0}{B}{(-P_{1},P_{2},P_{1})}{(-M_{1},M_{2},M_{1})}
  \MOOJointRow{\{E\mathbin{\Vert} C_{2z}\}}{(-n_{x},-n_{y},-n_{x})}{0}{B}{(P_{1},-P_{2},P_{1})}{(M_{1},-M_{2},M_{1})}
  \MOOJointRow{\{E\mathbin{\Vert} C_{2y}\}}{(-n_{x},n_{y},n_{x})}{0}{B}{(P_{1},P_{2},-P_{1})}{(M_{1},M_{2},-M_{1})}
  \MOOJointRow{\{E\mathbin{\Vert} C_{2x}\}}{(n_{x},-n_{y},n_{x})}{0}{B}{(-P_{1},-P_{2},-P_{1})}{(-M_{1},-M_{2},-M_{1})}
  \MOOJointRow{\{E\mathbin{\Vert} C_{31}^{+}\}}{(-n_{x},n_{x},n_{y})}{0}{B}{(P_{1},-P_{1},P_{2})}{(M_{1},-M_{1},M_{2})}
  \MOOJointRow{\{E\mathbin{\Vert} C_{34}^{+}\}}{(-n_{x},-n_{x},-n_{y})}{0}{B}{(P_{1},P_{1},-P_{2})}{(M_{1},M_{1},-M_{2})}
  \MOOJointRow{\{E\mathbin{\Vert} C_{33}^{+}\}}{(n_{x},-n_{x},n_{y})}{0}{B}{(-P_{1},P_{1},P_{2})}{(-M_{1},M_{1},M_{2})}
  \MOOJointRow{\{E\mathbin{\Vert} C_{32}^{+}\}}{(n_{x},n_{x},-n_{y})}{0}{B}{(-P_{1},-P_{1},-P_{2})}{(-M_{1},-M_{1},-M_{2})}
  \MOOJointRow{\{E\mathbin{\Vert} C_{31}^{-}\}}{(n_{y},-n_{x},n_{x})}{0}{B}{(P_{2},P_{1},-P_{1})}{(M_{2},M_{1},-M_{1})}
  \MOOJointRow{\{E\mathbin{\Vert} C_{33}^{-}\}}{(-n_{y},-n_{x},-n_{x})}{0}{B}{(-P_{2},P_{1},P_{1})}{(-M_{2},M_{1},M_{1})}
  \MOOJointRow{\{E\mathbin{\Vert} C_{32}^{-}\}}{(n_{y},n_{x},-n_{x})}{0}{B}{(P_{2},-P_{1},P_{1})}{(M_{2},-M_{1},M_{1})}
  \MOOJointRow{\{E\mathbin{\Vert} C_{34}^{-}\}}{(-n_{y},n_{x},n_{x})}{0}{B}{(-P_{2},-P_{1},-P_{1})}{(-M_{2},-M_{1},-M_{1})}
  \MOOJointRow{\{E\mathbin{\Vert} \sigma_{db}\}}{(-n_{y},-n_{x},n_{x})}{0}{-B}{(P_{2},-P_{1},P_{1})}{(-M_{2},M_{1},-M_{1})}
  \MOOJointRow{\{E\mathbin{\Vert} \sigma_{da}\}}{(n_{y},n_{x},n_{x})}{0}{-B}{(-P_{2},P_{1},P_{1})}{(M_{2},-M_{1},-M_{1})}
  \MOOJointRow{\{E\mathbin{\Vert} S_{4z}^{-}\}}{(-n_{y},n_{x},-n_{x})}{0}{-B}{(P_{2},P_{1},-P_{1})}{(-M_{2},-M_{1},M_{1})}
  \MOOJointRow{\{E\mathbin{\Vert} S_{4z}^{+}\}}{(n_{y},-n_{x},-n_{x})}{0}{-B}{(-P_{2},-P_{1},-P_{1})}{(M_{2},M_{1},M_{1})}
  \MOOJointRow{\{E\mathbin{\Vert} \sigma_{df}\}}{(-n_{x},n_{x},-n_{y})}{0}{-B}{(-P_{1},P_{1},P_{2})}{(M_{1},-M_{1},-M_{2})}
  \MOOJointRow{\{E\mathbin{\Vert} S_{4x}^{-}\}}{(n_{x},n_{x},n_{y})}{0}{-B}{(P_{1},P_{1},-P_{2})}{(-M_{1},-M_{1},M_{2})}
  \MOOJointRow{\{E\mathbin{\Vert} S_{4x}^{+}\}}{(n_{x},-n_{x},-n_{y})}{0}{-B}{(P_{1},-P_{1},P_{2})}{(-M_{1},M_{1},-M_{2})}
  \MOOJointRow{\{E\mathbin{\Vert} \sigma_{dd}\}}{(-n_{x},-n_{x},n_{y})}{0}{-B}{(-P_{1},-P_{1},-P_{2})}{(M_{1},M_{1},M_{2})}
  \MOOJointRow{\{E\mathbin{\Vert} \sigma_{de}\}}{(n_{x},-n_{y},-n_{x})}{0}{-B}{(P_{1},P_{2},-P_{1})}{(-M_{1},-M_{2},M_{1})}
  \MOOJointRow{\{E\mathbin{\Vert} S_{4y}^{+}\}}{(n_{x},n_{y},n_{x})}{0}{-B}{(P_{1},-P_{2},P_{1})}{(-M_{1},M_{2},-M_{1})}
  \MOOJointRow{\{E\mathbin{\Vert} \sigma_{dc}\}}{(-n_{x},-n_{y},n_{x})}{0}{-B}{(-P_{1},P_{2},P_{1})}{(M_{1},-M_{2},-M_{1})}
  \MOOJointRow{\{E\mathbin{\Vert} S_{4y}^{-}\}}{(-n_{x},n_{y},-n_{x})}{0}{-B}{(-P_{1},-P_{2},-P_{1})}{(M_{1},M_{2},M_{1})}
}
\MOOJointClass{48}{f}{\(G_{f}=\bigl\{\)\(\{E\mathbin{\Vert} E\}\)\(\bigr\}\)}{
  \MOOJointRow{\{E\mathbin{\Vert} E\}}{(n_{x},n_{y},n_{z})}{A}{B}{(P_{3},P_{2},P_{1})}{(M_{3},M_{2},M_{1})}
  \MOOJointRow{\{E\mathbin{\Vert} C_{2z}\}}{(-n_{x},-n_{y},n_{z})}{A}{B}{(-P_{3},-P_{2},P_{1})}{(-M_{3},-M_{2},M_{1})}
  \MOOJointRow{\{E\mathbin{\Vert} C_{2y}\}}{(-n_{x},n_{y},-n_{z})}{A}{B}{(-P_{3},P_{2},-P_{1})}{(-M_{3},M_{2},-M_{1})}
  \MOOJointRow{\{E\mathbin{\Vert} C_{2x}\}}{(n_{x},-n_{y},-n_{z})}{A}{B}{(P_{3},-P_{2},-P_{1})}{(M_{3},-M_{2},-M_{1})}
  \MOOJointRow{\{E\mathbin{\Vert} C_{31}^{+}\}}{(n_{z},n_{x},n_{y})}{A}{B}{(P_{1},P_{3},P_{2})}{(M_{1},M_{3},M_{2})}
  \MOOJointRow{\{E\mathbin{\Vert} C_{34}^{+}\}}{(n_{z},-n_{x},-n_{y})}{A}{B}{(P_{1},-P_{3},-P_{2})}{(M_{1},-M_{3},-M_{2})}
  \MOOJointRow{\{E\mathbin{\Vert} C_{33}^{+}\}}{(-n_{z},-n_{x},n_{y})}{A}{B}{(-P_{1},-P_{3},P_{2})}{(-M_{1},-M_{3},M_{2})}
  \MOOJointRow{\{E\mathbin{\Vert} C_{32}^{+}\}}{(-n_{z},n_{x},-n_{y})}{A}{B}{(-P_{1},P_{3},-P_{2})}{(-M_{1},M_{3},-M_{2})}
  \MOOJointRow{\{E\mathbin{\Vert} C_{31}^{-}\}}{(n_{y},n_{z},n_{x})}{A}{B}{(P_{2},P_{1},P_{3})}{(M_{2},M_{1},M_{3})}
  \MOOJointRow{\{E\mathbin{\Vert} C_{33}^{-}\}}{(-n_{y},n_{z},-n_{x})}{A}{B}{(-P_{2},P_{1},-P_{3})}{(-M_{2},M_{1},-M_{3})}
  \MOOJointRow{\{E\mathbin{\Vert} C_{32}^{-}\}}{(n_{y},-n_{z},-n_{x})}{A}{B}{(P_{2},-P_{1},-P_{3})}{(M_{2},-M_{1},-M_{3})}
  \MOOJointRow{\{E\mathbin{\Vert} C_{34}^{-}\}}{(-n_{y},-n_{z},n_{x})}{A}{B}{(-P_{2},-P_{1},P_{3})}{(-M_{2},-M_{1},M_{3})}
  \MOOJointRow{\{E\mathbin{\Vert} \sigma_{db}\}}{(-n_{y},-n_{x},-n_{z})}{-A}{-B}{(P_{2},P_{3},P_{1})}{(-M_{2},-M_{3},-M_{1})}
  \MOOJointRow{\{E\mathbin{\Vert} \sigma_{da}\}}{(n_{y},n_{x},-n_{z})}{-A}{-B}{(-P_{2},-P_{3},P_{1})}{(M_{2},M_{3},-M_{1})}
  \MOOJointRow{\{E\mathbin{\Vert} S_{4z}^{-}\}}{(-n_{y},n_{x},n_{z})}{-A}{-B}{(P_{2},-P_{3},-P_{1})}{(-M_{2},M_{3},M_{1})}
  \MOOJointRow{\{E\mathbin{\Vert} S_{4z}^{+}\}}{(n_{y},-n_{x},n_{z})}{-A}{-B}{(-P_{2},P_{3},-P_{1})}{(M_{2},-M_{3},M_{1})}
  \MOOJointRow{\{E\mathbin{\Vert} \sigma_{df}\}}{(-n_{x},-n_{z},-n_{y})}{-A}{-B}{(P_{3},P_{1},P_{2})}{(-M_{3},-M_{1},-M_{2})}
  \MOOJointRow{\{E\mathbin{\Vert} S_{4x}^{-}\}}{(n_{x},-n_{z},n_{y})}{-A}{-B}{(-P_{3},P_{1},-P_{2})}{(M_{3},-M_{1},M_{2})}
  \MOOJointRow{\{E\mathbin{\Vert} S_{4x}^{+}\}}{(n_{x},n_{z},-n_{y})}{-A}{-B}{(-P_{3},-P_{1},P_{2})}{(M_{3},M_{1},-M_{2})}
  \MOOJointRow{\{E\mathbin{\Vert} \sigma_{dd}\}}{(-n_{x},n_{z},n_{y})}{-A}{-B}{(P_{3},-P_{1},-P_{2})}{(-M_{3},M_{1},M_{2})}
  \MOOJointRow{\{E\mathbin{\Vert} \sigma_{de}\}}{(-n_{z},-n_{y},-n_{x})}{-A}{-B}{(P_{1},P_{2},P_{3})}{(-M_{1},-M_{2},-M_{3})}
  \MOOJointRow{\{E\mathbin{\Vert} S_{4y}^{+}\}}{(-n_{z},n_{y},n_{x})}{-A}{-B}{(P_{1},-P_{2},-P_{3})}{(-M_{1},M_{2},M_{3})}
  \MOOJointRow{\{E\mathbin{\Vert} \sigma_{dc}\}}{(n_{z},-n_{y},n_{x})}{-A}{-B}{(-P_{1},P_{2},-P_{3})}{(M_{1},-M_{2},M_{3})}
  \MOOJointRow{\{E\mathbin{\Vert} S_{4y}^{-}\}}{(n_{z},n_{y},-n_{x})}{-A}{-B}{(-P_{1},-P_{2},P_{3})}{(M_{1},M_{2},-M_{3})}
  \MOOJointRow{\{C_{2\perp}\Theta\mathbin{\Vert} E\}}{(-n_{x},-n_{y},-n_{z})}{A}{-B}{(P_{3},P_{2},P_{1})}{(-M_{3},-M_{2},-M_{1})}
  \MOOJointRow{\{C_{2\perp}\Theta\mathbin{\Vert} C_{2z}\}}{(n_{x},n_{y},-n_{z})}{A}{-B}{(-P_{3},-P_{2},P_{1})}{(M_{3},M_{2},-M_{1})}
  \MOOJointRow{\{C_{2\perp}\Theta\mathbin{\Vert} C_{2y}\}}{(n_{x},-n_{y},n_{z})}{A}{-B}{(-P_{3},P_{2},-P_{1})}{(M_{3},-M_{2},M_{1})}
  \MOOJointRow{\{C_{2\perp}\Theta\mathbin{\Vert} C_{2x}\}}{(-n_{x},n_{y},n_{z})}{A}{-B}{(P_{3},-P_{2},-P_{1})}{(-M_{3},M_{2},M_{1})}
  \MOOJointRow{\{C_{2\perp}\Theta\mathbin{\Vert} C_{31}^{+}\}}{(-n_{z},-n_{x},-n_{y})}{A}{-B}{(P_{1},P_{3},P_{2})}{(-M_{1},-M_{3},-M_{2})}
  \MOOJointRow{\{C_{2\perp}\Theta\mathbin{\Vert} C_{34}^{+}\}}{(-n_{z},n_{x},n_{y})}{A}{-B}{(P_{1},-P_{3},-P_{2})}{(-M_{1},M_{3},M_{2})}
  \MOOJointRow{\{C_{2\perp}\Theta\mathbin{\Vert} C_{33}^{+}\}}{(n_{z},n_{x},-n_{y})}{A}{-B}{(-P_{1},-P_{3},P_{2})}{(M_{1},M_{3},-M_{2})}
  \MOOJointRow{\{C_{2\perp}\Theta\mathbin{\Vert} C_{32}^{+}\}}{(n_{z},-n_{x},n_{y})}{A}{-B}{(-P_{1},P_{3},-P_{2})}{(M_{1},-M_{3},M_{2})}
  \MOOJointRow{\{C_{2\perp}\Theta\mathbin{\Vert} C_{31}^{-}\}}{(-n_{y},-n_{z},-n_{x})}{A}{-B}{(P_{2},P_{1},P_{3})}{(-M_{2},-M_{1},-M_{3})}
  \MOOJointRow{\{C_{2\perp}\Theta\mathbin{\Vert} C_{33}^{-}\}}{(n_{y},-n_{z},n_{x})}{A}{-B}{(-P_{2},P_{1},-P_{3})}{(M_{2},-M_{1},M_{3})}
  \MOOJointRow{\{C_{2\perp}\Theta\mathbin{\Vert} C_{32}^{-}\}}{(-n_{y},n_{z},n_{x})}{A}{-B}{(P_{2},-P_{1},-P_{3})}{(-M_{2},M_{1},M_{3})}
  \MOOJointRow{\{C_{2\perp}\Theta\mathbin{\Vert} C_{34}^{-}\}}{(n_{y},n_{z},-n_{x})}{A}{-B}{(-P_{2},-P_{1},P_{3})}{(M_{2},M_{1},-M_{3})}
  \MOOJointRow{\{C_{2\perp}\Theta\mathbin{\Vert} \sigma_{db}\}}{(n_{y},n_{x},n_{z})}{-A}{B}{(P_{2},P_{3},P_{1})}{(M_{2},M_{3},M_{1})}
  \MOOJointRow{\{C_{2\perp}\Theta\mathbin{\Vert} \sigma_{da}\}}{(-n_{y},-n_{x},n_{z})}{-A}{B}{(-P_{2},-P_{3},P_{1})}{(-M_{2},-M_{3},M_{1})}
  \MOOJointRow{\{C_{2\perp}\Theta\mathbin{\Vert} S_{4z}^{-}\}}{(n_{y},-n_{x},-n_{z})}{-A}{B}{(P_{2},-P_{3},-P_{1})}{(M_{2},-M_{3},-M_{1})}
  \MOOJointRow{\{C_{2\perp}\Theta\mathbin{\Vert} S_{4z}^{+}\}}{(-n_{y},n_{x},-n_{z})}{-A}{B}{(-P_{2},P_{3},-P_{1})}{(-M_{2},M_{3},-M_{1})}
  \MOOJointRow{\{C_{2\perp}\Theta\mathbin{\Vert} \sigma_{df}\}}{(n_{x},n_{z},n_{y})}{-A}{B}{(P_{3},P_{1},P_{2})}{(M_{3},M_{1},M_{2})}
  \MOOJointRow{\{C_{2\perp}\Theta\mathbin{\Vert} S_{4x}^{-}\}}{(-n_{x},n_{z},-n_{y})}{-A}{B}{(-P_{3},P_{1},-P_{2})}{(-M_{3},M_{1},-M_{2})}
  \MOOJointRow{\{C_{2\perp}\Theta\mathbin{\Vert} S_{4x}^{+}\}}{(-n_{x},-n_{z},n_{y})}{-A}{B}{(-P_{3},-P_{1},P_{2})}{(-M_{3},-M_{1},M_{2})}
  \MOOJointRow{\{C_{2\perp}\Theta\mathbin{\Vert} \sigma_{dd}\}}{(n_{x},-n_{z},-n_{y})}{-A}{B}{(P_{3},-P_{1},-P_{2})}{(M_{3},-M_{1},-M_{2})}
  \MOOJointRow{\{C_{2\perp}\Theta\mathbin{\Vert} \sigma_{de}\}}{(n_{z},n_{y},n_{x})}{-A}{B}{(P_{1},P_{2},P_{3})}{(M_{1},M_{2},M_{3})}
  \MOOJointRow{\{C_{2\perp}\Theta\mathbin{\Vert} S_{4y}^{+}\}}{(n_{z},-n_{y},-n_{x})}{-A}{B}{(P_{1},-P_{2},-P_{3})}{(M_{1},-M_{2},-M_{3})}
  \MOOJointRow{\{C_{2\perp}\Theta\mathbin{\Vert} \sigma_{dc}\}}{(-n_{z},n_{y},-n_{x})}{-A}{B}{(-P_{1},P_{2},-P_{3})}{(-M_{1},M_{2},-M_{3})}
  \MOOJointRow{\{C_{2\perp}\Theta\mathbin{\Vert} S_{4y}^{-}\}}{(-n_{z},-n_{y},n_{x})}{-A}{B}{(-P_{1},-P_{2},P_{3})}{(-M_{1},-M_{2},M_{3})}
}
\MOOJointEndTable

\MOOJointTable{Wyckoff MOOs and tensorial forms for \mbox{\texttt{215.1.2.1.L}}, \mbox{\texttt{216.1.2.1.L}}, \mbox{\texttt{217.1.2.1.L}}, \mbox{\texttt{218.1.2.1.L}}, \mbox{\texttt{219.1.2.1.L}}, \mbox{\texttt{220.1.2.1.L}}}{tab:magnetic-orientation-168,tab:moo-responses-168}
\MOOJointClass{6}{a}{\(G_{a}=\bigl\{\)\(\{E\mathbin{\Vert} E\}\),\allowbreak{} \(\{E\mathbin{\Vert} C_{2y}\}\),\allowbreak{} \(\{\Theta\mathbin{\Vert} S_{4y}^{+}\}\),\allowbreak{} \(\{\Theta\mathbin{\Vert} S_{4y}^{-}\}\),\allowbreak{} \(\{C_{2\perp}\Theta\mathbin{\Vert} C_{2z}\}\),\allowbreak{} \(\{C_{2\perp}\Theta\mathbin{\Vert} C_{2x}\}\),\allowbreak{} \(\{C_{2\perp}\mathbin{\Vert} \sigma_{de}\}\),\allowbreak{} \(\{C_{2\perp}\mathbin{\Vert} \sigma_{dc}\}\)\(\bigr\}\)}{
  \MOOJointRow{\{E\mathbin{\Vert} E\}}{(0,1,0)}{0}{0}{(0,0,0)}{(0,0,0)}
  \MOOJointRow{\{E\mathbin{\Vert} C_{2z}\}}{(0,-1,0)}{0}{0}{(0,0,0)}{(0,0,0)}
  \MOOJointRow{\{E\mathbin{\Vert} C_{31}^{+}\}}{(0,0,1)}{0}{0}{(0,0,0)}{(0,0,0)}
  \MOOJointRow{\{E\mathbin{\Vert} C_{34}^{+}\}}{(0,0,-1)}{0}{0}{(0,0,0)}{(0,0,0)}
  \MOOJointRow{\{E\mathbin{\Vert} C_{31}^{-}\}}{(1,0,0)}{0}{0}{(0,0,0)}{(0,0,0)}
  \MOOJointRow{\{E\mathbin{\Vert} C_{33}^{-}\}}{(-1,0,0)}{0}{0}{(0,0,0)}{(0,0,0)}
}
\MOOJointClass{8}{b}{\(G_{b}=\bigl\{\)\(\{E\mathbin{\Vert} E\}\),\allowbreak{} \(\{E\mathbin{\Vert} C_{31}^{+}\}\),\allowbreak{} \(\{E\mathbin{\Vert} C_{31}^{-}\}\),\allowbreak{} \(\{C_{2\perp}\mathbin{\Vert} \sigma_{db}\}\),\allowbreak{} \(\{C_{2\perp}\mathbin{\Vert} \sigma_{df}\}\),\allowbreak{} \(\{C_{2\perp}\mathbin{\Vert} \sigma_{de}\}\)\(\bigr\}\)}{
  \MOOJointRow{\{E\mathbin{\Vert} E\}}{(1,1,1)}{0}{0}{(P_{1},P_{1},P_{1})}{(0,0,0)}
  \MOOJointRow{\{E\mathbin{\Vert} C_{2z}\}}{(-1,-1,1)}{0}{0}{(-P_{1},-P_{1},P_{1})}{(0,0,0)}
  \MOOJointRow{\{E\mathbin{\Vert} C_{2y}\}}{(-1,1,-1)}{0}{0}{(-P_{1},P_{1},-P_{1})}{(0,0,0)}
  \MOOJointRow{\{E\mathbin{\Vert} C_{2x}\}}{(1,-1,-1)}{0}{0}{(P_{1},-P_{1},-P_{1})}{(0,0,0)}
  \MOOJointRow{\{\Theta\mathbin{\Vert} \sigma_{db}\}}{(-1,-1,-1)}{0}{0}{(P_{1},P_{1},P_{1})}{(0,0,0)}
  \MOOJointRow{\{\Theta\mathbin{\Vert} \sigma_{da}\}}{(1,1,-1)}{0}{0}{(-P_{1},-P_{1},P_{1})}{(0,0,0)}
  \MOOJointRow{\{\Theta\mathbin{\Vert} S_{4z}^{-}\}}{(-1,1,1)}{0}{0}{(P_{1},-P_{1},-P_{1})}{(0,0,0)}
  \MOOJointRow{\{\Theta\mathbin{\Vert} S_{4z}^{+}\}}{(1,-1,1)}{0}{0}{(-P_{1},P_{1},-P_{1})}{(0,0,0)}
}
\MOOJointClass{12}{c}{\(G_{c}=\bigl\{\)\(\{E\mathbin{\Vert} E\}\),\allowbreak{} \(\{\Theta\mathbin{\Vert} \sigma_{dc}\}\),\allowbreak{} \(\{C_{2\perp}\Theta\mathbin{\Vert} C_{2y}\}\),\allowbreak{} \(\{C_{2\perp}\mathbin{\Vert} \sigma_{de}\}\)\(\bigr\}\)}{
  \MOOJointRow{\{E\mathbin{\Vert} E\}}{(1,0,1)}{0}{0}{(0,P_{1},0)}{(-M_{1},0,M_{1})}
  \MOOJointRow{\{E\mathbin{\Vert} C_{2z}\}}{(-1,0,1)}{0}{0}{(0,-P_{1},0)}{(M_{1},0,M_{1})}
  \MOOJointRow{\{E\mathbin{\Vert} C_{2y}\}}{(-1,0,-1)}{0}{0}{(0,P_{1},0)}{(M_{1},0,-M_{1})}
  \MOOJointRow{\{E\mathbin{\Vert} C_{2x}\}}{(1,0,-1)}{0}{0}{(0,-P_{1},0)}{(-M_{1},0,-M_{1})}
  \MOOJointRow{\{E\mathbin{\Vert} C_{31}^{+}\}}{(1,1,0)}{0}{0}{(0,0,P_{1})}{(M_{1},-M_{1},0)}
  \MOOJointRow{\{E\mathbin{\Vert} C_{34}^{+}\}}{(1,-1,0)}{0}{0}{(0,0,-P_{1})}{(M_{1},M_{1},0)}
  \MOOJointRow{\{E\mathbin{\Vert} C_{33}^{+}\}}{(-1,-1,0)}{0}{0}{(0,0,P_{1})}{(-M_{1},M_{1},0)}
  \MOOJointRow{\{E\mathbin{\Vert} C_{32}^{+}\}}{(-1,1,0)}{0}{0}{(0,0,-P_{1})}{(-M_{1},-M_{1},0)}
  \MOOJointRow{\{E\mathbin{\Vert} C_{31}^{-}\}}{(0,1,1)}{0}{0}{(P_{1},0,0)}{(0,M_{1},-M_{1})}
  \MOOJointRow{\{E\mathbin{\Vert} C_{33}^{-}\}}{(0,1,-1)}{0}{0}{(-P_{1},0,0)}{(0,M_{1},M_{1})}
  \MOOJointRow{\{E\mathbin{\Vert} C_{32}^{-}\}}{(0,-1,-1)}{0}{0}{(P_{1},0,0)}{(0,-M_{1},M_{1})}
  \MOOJointRow{\{E\mathbin{\Vert} C_{34}^{-}\}}{(0,-1,1)}{0}{0}{(-P_{1},0,0)}{(0,-M_{1},-M_{1})}
}
\MOOJointClass{24}{d}{\(G_{d}=\bigl\{\)\(\{E\mathbin{\Vert} E\}\),\allowbreak{} \(\{C_{2\perp}\Theta\mathbin{\Vert} C_{2y}\}\)\(\bigr\}\)}{
  \MOOJointRow{\{E\mathbin{\Vert} E\}}{(n_{x},0,n_{z})}{A}{0}{(0,P_{1},0)}{(M_{2},0,M_{1})}
  \MOOJointRow{\{E\mathbin{\Vert} C_{2z}\}}{(-n_{x},0,n_{z})}{A}{0}{(0,-P_{1},0)}{(-M_{2},0,M_{1})}
  \MOOJointRow{\{E\mathbin{\Vert} C_{2y}\}}{(-n_{x},0,-n_{z})}{A}{0}{(0,P_{1},0)}{(-M_{2},0,-M_{1})}
  \MOOJointRow{\{E\mathbin{\Vert} C_{2x}\}}{(n_{x},0,-n_{z})}{A}{0}{(0,-P_{1},0)}{(M_{2},0,-M_{1})}
  \MOOJointRow{\{E\mathbin{\Vert} C_{31}^{+}\}}{(n_{z},n_{x},0)}{A}{0}{(0,0,P_{1})}{(M_{1},M_{2},0)}
  \MOOJointRow{\{E\mathbin{\Vert} C_{34}^{+}\}}{(n_{z},-n_{x},0)}{A}{0}{(0,0,-P_{1})}{(M_{1},-M_{2},0)}
  \MOOJointRow{\{E\mathbin{\Vert} C_{33}^{+}\}}{(-n_{z},-n_{x},0)}{A}{0}{(0,0,P_{1})}{(-M_{1},-M_{2},0)}
  \MOOJointRow{\{E\mathbin{\Vert} C_{32}^{+}\}}{(-n_{z},n_{x},0)}{A}{0}{(0,0,-P_{1})}{(-M_{1},M_{2},0)}
  \MOOJointRow{\{E\mathbin{\Vert} C_{31}^{-}\}}{(0,n_{z},n_{x})}{A}{0}{(P_{1},0,0)}{(0,M_{1},M_{2})}
  \MOOJointRow{\{E\mathbin{\Vert} C_{33}^{-}\}}{(0,n_{z},-n_{x})}{A}{0}{(-P_{1},0,0)}{(0,M_{1},-M_{2})}
  \MOOJointRow{\{E\mathbin{\Vert} C_{32}^{-}\}}{(0,-n_{z},-n_{x})}{A}{0}{(P_{1},0,0)}{(0,-M_{1},-M_{2})}
  \MOOJointRow{\{E\mathbin{\Vert} C_{34}^{-}\}}{(0,-n_{z},n_{x})}{A}{0}{(-P_{1},0,0)}{(0,-M_{1},M_{2})}
  \MOOJointRow{\{\Theta\mathbin{\Vert} \sigma_{db}\}}{(0,-n_{x},-n_{z})}{-A}{0}{(P_{1},0,0)}{(0,M_{2},M_{1})}
  \MOOJointRow{\{\Theta\mathbin{\Vert} \sigma_{da}\}}{(0,n_{x},-n_{z})}{-A}{0}{(-P_{1},0,0)}{(0,-M_{2},M_{1})}
  \MOOJointRow{\{\Theta\mathbin{\Vert} S_{4z}^{-}\}}{(0,n_{x},n_{z})}{-A}{0}{(P_{1},0,0)}{(0,-M_{2},-M_{1})}
  \MOOJointRow{\{\Theta\mathbin{\Vert} S_{4z}^{+}\}}{(0,-n_{x},n_{z})}{-A}{0}{(-P_{1},0,0)}{(0,M_{2},-M_{1})}
  \MOOJointRow{\{\Theta\mathbin{\Vert} \sigma_{df}\}}{(-n_{x},-n_{z},0)}{-A}{0}{(0,0,P_{1})}{(M_{2},M_{1},0)}
  \MOOJointRow{\{\Theta\mathbin{\Vert} S_{4x}^{-}\}}{(n_{x},-n_{z},0)}{-A}{0}{(0,0,-P_{1})}{(-M_{2},M_{1},0)}
  \MOOJointRow{\{\Theta\mathbin{\Vert} S_{4x}^{+}\}}{(n_{x},n_{z},0)}{-A}{0}{(0,0,P_{1})}{(-M_{2},-M_{1},0)}
  \MOOJointRow{\{\Theta\mathbin{\Vert} \sigma_{dd}\}}{(-n_{x},n_{z},0)}{-A}{0}{(0,0,-P_{1})}{(M_{2},-M_{1},0)}
  \MOOJointRow{\{\Theta\mathbin{\Vert} \sigma_{de}\}}{(-n_{z},0,-n_{x})}{-A}{0}{(0,P_{1},0)}{(M_{1},0,M_{2})}
  \MOOJointRow{\{\Theta\mathbin{\Vert} S_{4y}^{+}\}}{(-n_{z},0,n_{x})}{-A}{0}{(0,-P_{1},0)}{(M_{1},0,-M_{2})}
  \MOOJointRow{\{\Theta\mathbin{\Vert} \sigma_{dc}\}}{(n_{z},0,n_{x})}{-A}{0}{(0,P_{1},0)}{(-M_{1},0,-M_{2})}
  \MOOJointRow{\{\Theta\mathbin{\Vert} S_{4y}^{-}\}}{(n_{z},0,-n_{x})}{-A}{0}{(0,-P_{1},0)}{(-M_{1},0,M_{2})}
}
\MOOJointClass{24}{e}{\(G_{e}=\bigl\{\)\(\{E\mathbin{\Vert} E\}\),\allowbreak{} \(\{C_{2\perp}\mathbin{\Vert} \sigma_{dc}\}\)\(\bigr\}\)}{
  \MOOJointRow{\{E\mathbin{\Vert} E\}}{(n_{x},n_{y},-n_{x})}{0}{0}{(-P_{1},P_{2},P_{1})}{(M_{1},0,M_{1})}
  \MOOJointRow{\{E\mathbin{\Vert} C_{2z}\}}{(-n_{x},-n_{y},-n_{x})}{0}{0}{(P_{1},-P_{2},P_{1})}{(-M_{1},0,M_{1})}
  \MOOJointRow{\{E\mathbin{\Vert} C_{2y}\}}{(-n_{x},n_{y},n_{x})}{0}{0}{(P_{1},P_{2},-P_{1})}{(-M_{1},0,-M_{1})}
  \MOOJointRow{\{E\mathbin{\Vert} C_{2x}\}}{(n_{x},-n_{y},n_{x})}{0}{0}{(-P_{1},-P_{2},-P_{1})}{(M_{1},0,-M_{1})}
  \MOOJointRow{\{E\mathbin{\Vert} C_{31}^{+}\}}{(-n_{x},n_{x},n_{y})}{0}{0}{(P_{1},-P_{1},P_{2})}{(M_{1},M_{1},0)}
  \MOOJointRow{\{E\mathbin{\Vert} C_{34}^{+}\}}{(-n_{x},-n_{x},-n_{y})}{0}{0}{(P_{1},P_{1},-P_{2})}{(M_{1},-M_{1},0)}
  \MOOJointRow{\{E\mathbin{\Vert} C_{33}^{+}\}}{(n_{x},-n_{x},n_{y})}{0}{0}{(-P_{1},P_{1},P_{2})}{(-M_{1},-M_{1},0)}
  \MOOJointRow{\{E\mathbin{\Vert} C_{32}^{+}\}}{(n_{x},n_{x},-n_{y})}{0}{0}{(-P_{1},-P_{1},-P_{2})}{(-M_{1},M_{1},0)}
  \MOOJointRow{\{E\mathbin{\Vert} C_{31}^{-}\}}{(n_{y},-n_{x},n_{x})}{0}{0}{(P_{2},P_{1},-P_{1})}{(0,M_{1},M_{1})}
  \MOOJointRow{\{E\mathbin{\Vert} C_{33}^{-}\}}{(-n_{y},-n_{x},-n_{x})}{0}{0}{(-P_{2},P_{1},P_{1})}{(0,M_{1},-M_{1})}
  \MOOJointRow{\{E\mathbin{\Vert} C_{32}^{-}\}}{(n_{y},n_{x},-n_{x})}{0}{0}{(P_{2},-P_{1},P_{1})}{(0,-M_{1},-M_{1})}
  \MOOJointRow{\{E\mathbin{\Vert} C_{34}^{-}\}}{(-n_{y},n_{x},n_{x})}{0}{0}{(-P_{2},-P_{1},-P_{1})}{(0,-M_{1},M_{1})}
  \MOOJointRow{\{\Theta\mathbin{\Vert} \sigma_{db}\}}{(-n_{y},-n_{x},n_{x})}{0}{0}{(P_{2},-P_{1},P_{1})}{(0,M_{1},M_{1})}
  \MOOJointRow{\{\Theta\mathbin{\Vert} \sigma_{da}\}}{(n_{y},n_{x},n_{x})}{0}{0}{(-P_{2},P_{1},P_{1})}{(0,-M_{1},M_{1})}
  \MOOJointRow{\{\Theta\mathbin{\Vert} S_{4z}^{-}\}}{(-n_{y},n_{x},-n_{x})}{0}{0}{(P_{2},P_{1},-P_{1})}{(0,-M_{1},-M_{1})}
  \MOOJointRow{\{\Theta\mathbin{\Vert} S_{4z}^{+}\}}{(n_{y},-n_{x},-n_{x})}{0}{0}{(-P_{2},-P_{1},-P_{1})}{(0,M_{1},-M_{1})}
  \MOOJointRow{\{\Theta\mathbin{\Vert} \sigma_{df}\}}{(-n_{x},n_{x},-n_{y})}{0}{0}{(-P_{1},P_{1},P_{2})}{(M_{1},M_{1},0)}
  \MOOJointRow{\{\Theta\mathbin{\Vert} S_{4x}^{-}\}}{(n_{x},n_{x},n_{y})}{0}{0}{(P_{1},P_{1},-P_{2})}{(-M_{1},M_{1},0)}
  \MOOJointRow{\{\Theta\mathbin{\Vert} S_{4x}^{+}\}}{(n_{x},-n_{x},-n_{y})}{0}{0}{(P_{1},-P_{1},P_{2})}{(-M_{1},-M_{1},0)}
  \MOOJointRow{\{\Theta\mathbin{\Vert} \sigma_{dd}\}}{(-n_{x},-n_{x},n_{y})}{0}{0}{(-P_{1},-P_{1},-P_{2})}{(M_{1},-M_{1},0)}
  \MOOJointRow{\{\Theta\mathbin{\Vert} \sigma_{de}\}}{(n_{x},-n_{y},-n_{x})}{0}{0}{(P_{1},P_{2},-P_{1})}{(M_{1},0,M_{1})}
  \MOOJointRow{\{\Theta\mathbin{\Vert} S_{4y}^{+}\}}{(n_{x},n_{y},n_{x})}{0}{0}{(P_{1},-P_{2},P_{1})}{(M_{1},0,-M_{1})}
  \MOOJointRow{\{\Theta\mathbin{\Vert} \sigma_{dc}\}}{(-n_{x},-n_{y},n_{x})}{0}{0}{(-P_{1},P_{2},P_{1})}{(-M_{1},0,-M_{1})}
  \MOOJointRow{\{\Theta\mathbin{\Vert} S_{4y}^{-}\}}{(-n_{x},n_{y},-n_{x})}{0}{0}{(-P_{1},-P_{2},-P_{1})}{(-M_{1},0,M_{1})}
}
\MOOJointClass{48}{f}{\(G_{f}=\bigl\{\)\(\{E\mathbin{\Vert} E\}\)\(\bigr\}\)}{
  \MOOJointRow{\{E\mathbin{\Vert} E\}}{(n_{x},n_{y},n_{z})}{A}{B}{(P_{3},P_{2},P_{1})}{(M_{3},M_{2},M_{1})}
  \MOOJointRow{\{E\mathbin{\Vert} C_{2z}\}}{(-n_{x},-n_{y},n_{z})}{A}{B}{(-P_{3},-P_{2},P_{1})}{(-M_{3},-M_{2},M_{1})}
  \MOOJointRow{\{E\mathbin{\Vert} C_{2y}\}}{(-n_{x},n_{y},-n_{z})}{A}{B}{(-P_{3},P_{2},-P_{1})}{(-M_{3},M_{2},-M_{1})}
  \MOOJointRow{\{E\mathbin{\Vert} C_{2x}\}}{(n_{x},-n_{y},-n_{z})}{A}{B}{(P_{3},-P_{2},-P_{1})}{(M_{3},-M_{2},-M_{1})}
  \MOOJointRow{\{E\mathbin{\Vert} C_{31}^{+}\}}{(n_{z},n_{x},n_{y})}{A}{B}{(P_{1},P_{3},P_{2})}{(M_{1},M_{3},M_{2})}
  \MOOJointRow{\{E\mathbin{\Vert} C_{34}^{+}\}}{(n_{z},-n_{x},-n_{y})}{A}{B}{(P_{1},-P_{3},-P_{2})}{(M_{1},-M_{3},-M_{2})}
  \MOOJointRow{\{E\mathbin{\Vert} C_{33}^{+}\}}{(-n_{z},-n_{x},n_{y})}{A}{B}{(-P_{1},-P_{3},P_{2})}{(-M_{1},-M_{3},M_{2})}
  \MOOJointRow{\{E\mathbin{\Vert} C_{32}^{+}\}}{(-n_{z},n_{x},-n_{y})}{A}{B}{(-P_{1},P_{3},-P_{2})}{(-M_{1},M_{3},-M_{2})}
  \MOOJointRow{\{E\mathbin{\Vert} C_{31}^{-}\}}{(n_{y},n_{z},n_{x})}{A}{B}{(P_{2},P_{1},P_{3})}{(M_{2},M_{1},M_{3})}
  \MOOJointRow{\{E\mathbin{\Vert} C_{33}^{-}\}}{(-n_{y},n_{z},-n_{x})}{A}{B}{(-P_{2},P_{1},-P_{3})}{(-M_{2},M_{1},-M_{3})}
  \MOOJointRow{\{E\mathbin{\Vert} C_{32}^{-}\}}{(n_{y},-n_{z},-n_{x})}{A}{B}{(P_{2},-P_{1},-P_{3})}{(M_{2},-M_{1},-M_{3})}
  \MOOJointRow{\{E\mathbin{\Vert} C_{34}^{-}\}}{(-n_{y},-n_{z},n_{x})}{A}{B}{(-P_{2},-P_{1},P_{3})}{(-M_{2},-M_{1},M_{3})}
  \MOOJointRow{\{\Theta\mathbin{\Vert} \sigma_{db}\}}{(-n_{y},-n_{x},-n_{z})}{-A}{B}{(P_{2},P_{3},P_{1})}{(M_{2},M_{3},M_{1})}
  \MOOJointRow{\{\Theta\mathbin{\Vert} \sigma_{da}\}}{(n_{y},n_{x},-n_{z})}{-A}{B}{(-P_{2},-P_{3},P_{1})}{(-M_{2},-M_{3},M_{1})}
  \MOOJointRow{\{\Theta\mathbin{\Vert} S_{4z}^{-}\}}{(-n_{y},n_{x},n_{z})}{-A}{B}{(P_{2},-P_{3},-P_{1})}{(M_{2},-M_{3},-M_{1})}
  \MOOJointRow{\{\Theta\mathbin{\Vert} S_{4z}^{+}\}}{(n_{y},-n_{x},n_{z})}{-A}{B}{(-P_{2},P_{3},-P_{1})}{(-M_{2},M_{3},-M_{1})}
  \MOOJointRow{\{\Theta\mathbin{\Vert} \sigma_{df}\}}{(-n_{x},-n_{z},-n_{y})}{-A}{B}{(P_{3},P_{1},P_{2})}{(M_{3},M_{1},M_{2})}
  \MOOJointRow{\{\Theta\mathbin{\Vert} S_{4x}^{-}\}}{(n_{x},-n_{z},n_{y})}{-A}{B}{(-P_{3},P_{1},-P_{2})}{(-M_{3},M_{1},-M_{2})}
  \MOOJointRow{\{\Theta\mathbin{\Vert} S_{4x}^{+}\}}{(n_{x},n_{z},-n_{y})}{-A}{B}{(-P_{3},-P_{1},P_{2})}{(-M_{3},-M_{1},M_{2})}
  \MOOJointRow{\{\Theta\mathbin{\Vert} \sigma_{dd}\}}{(-n_{x},n_{z},n_{y})}{-A}{B}{(P_{3},-P_{1},-P_{2})}{(M_{3},-M_{1},-M_{2})}
  \MOOJointRow{\{\Theta\mathbin{\Vert} \sigma_{de}\}}{(-n_{z},-n_{y},-n_{x})}{-A}{B}{(P_{1},P_{2},P_{3})}{(M_{1},M_{2},M_{3})}
  \MOOJointRow{\{\Theta\mathbin{\Vert} S_{4y}^{+}\}}{(-n_{z},n_{y},n_{x})}{-A}{B}{(P_{1},-P_{2},-P_{3})}{(M_{1},-M_{2},-M_{3})}
  \MOOJointRow{\{\Theta\mathbin{\Vert} \sigma_{dc}\}}{(n_{z},-n_{y},n_{x})}{-A}{B}{(-P_{1},P_{2},-P_{3})}{(-M_{1},M_{2},-M_{3})}
  \MOOJointRow{\{\Theta\mathbin{\Vert} S_{4y}^{-}\}}{(n_{z},n_{y},-n_{x})}{-A}{B}{(-P_{1},-P_{2},P_{3})}{(-M_{1},-M_{2},M_{3})}
  \MOOJointRow{\{C_{2\perp}\Theta\mathbin{\Vert} E\}}{(-n_{x},-n_{y},-n_{z})}{A}{-B}{(P_{3},P_{2},P_{1})}{(-M_{3},-M_{2},-M_{1})}
  \MOOJointRow{\{C_{2\perp}\Theta\mathbin{\Vert} C_{2z}\}}{(n_{x},n_{y},-n_{z})}{A}{-B}{(-P_{3},-P_{2},P_{1})}{(M_{3},M_{2},-M_{1})}
  \MOOJointRow{\{C_{2\perp}\Theta\mathbin{\Vert} C_{2y}\}}{(n_{x},-n_{y},n_{z})}{A}{-B}{(-P_{3},P_{2},-P_{1})}{(M_{3},-M_{2},M_{1})}
  \MOOJointRow{\{C_{2\perp}\Theta\mathbin{\Vert} C_{2x}\}}{(-n_{x},n_{y},n_{z})}{A}{-B}{(P_{3},-P_{2},-P_{1})}{(-M_{3},M_{2},M_{1})}
  \MOOJointRow{\{C_{2\perp}\Theta\mathbin{\Vert} C_{31}^{+}\}}{(-n_{z},-n_{x},-n_{y})}{A}{-B}{(P_{1},P_{3},P_{2})}{(-M_{1},-M_{3},-M_{2})}
  \MOOJointRow{\{C_{2\perp}\Theta\mathbin{\Vert} C_{34}^{+}\}}{(-n_{z},n_{x},n_{y})}{A}{-B}{(P_{1},-P_{3},-P_{2})}{(-M_{1},M_{3},M_{2})}
  \MOOJointRow{\{C_{2\perp}\Theta\mathbin{\Vert} C_{33}^{+}\}}{(n_{z},n_{x},-n_{y})}{A}{-B}{(-P_{1},-P_{3},P_{2})}{(M_{1},M_{3},-M_{2})}
  \MOOJointRow{\{C_{2\perp}\Theta\mathbin{\Vert} C_{32}^{+}\}}{(n_{z},-n_{x},n_{y})}{A}{-B}{(-P_{1},P_{3},-P_{2})}{(M_{1},-M_{3},M_{2})}
  \MOOJointRow{\{C_{2\perp}\Theta\mathbin{\Vert} C_{31}^{-}\}}{(-n_{y},-n_{z},-n_{x})}{A}{-B}{(P_{2},P_{1},P_{3})}{(-M_{2},-M_{1},-M_{3})}
  \MOOJointRow{\{C_{2\perp}\Theta\mathbin{\Vert} C_{33}^{-}\}}{(n_{y},-n_{z},n_{x})}{A}{-B}{(-P_{2},P_{1},-P_{3})}{(M_{2},-M_{1},M_{3})}
  \MOOJointRow{\{C_{2\perp}\Theta\mathbin{\Vert} C_{32}^{-}\}}{(-n_{y},n_{z},n_{x})}{A}{-B}{(P_{2},-P_{1},-P_{3})}{(-M_{2},M_{1},M_{3})}
  \MOOJointRow{\{C_{2\perp}\Theta\mathbin{\Vert} C_{34}^{-}\}}{(n_{y},n_{z},-n_{x})}{A}{-B}{(-P_{2},-P_{1},P_{3})}{(M_{2},M_{1},-M_{3})}
  \MOOJointRow{\{C_{2\perp}\mathbin{\Vert} \sigma_{db}\}}{(n_{y},n_{x},n_{z})}{-A}{-B}{(P_{2},P_{3},P_{1})}{(-M_{2},-M_{3},-M_{1})}
  \MOOJointRow{\{C_{2\perp}\mathbin{\Vert} \sigma_{da}\}}{(-n_{y},-n_{x},n_{z})}{-A}{-B}{(-P_{2},-P_{3},P_{1})}{(M_{2},M_{3},-M_{1})}
  \MOOJointRow{\{C_{2\perp}\mathbin{\Vert} S_{4z}^{-}\}}{(n_{y},-n_{x},-n_{z})}{-A}{-B}{(P_{2},-P_{3},-P_{1})}{(-M_{2},M_{3},M_{1})}
  \MOOJointRow{\{C_{2\perp}\mathbin{\Vert} S_{4z}^{+}\}}{(-n_{y},n_{x},-n_{z})}{-A}{-B}{(-P_{2},P_{3},-P_{1})}{(M_{2},-M_{3},M_{1})}
  \MOOJointRow{\{C_{2\perp}\mathbin{\Vert} \sigma_{df}\}}{(n_{x},n_{z},n_{y})}{-A}{-B}{(P_{3},P_{1},P_{2})}{(-M_{3},-M_{1},-M_{2})}
  \MOOJointRow{\{C_{2\perp}\mathbin{\Vert} S_{4x}^{-}\}}{(-n_{x},n_{z},-n_{y})}{-A}{-B}{(-P_{3},P_{1},-P_{2})}{(M_{3},-M_{1},M_{2})}
  \MOOJointRow{\{C_{2\perp}\mathbin{\Vert} S_{4x}^{+}\}}{(-n_{x},-n_{z},n_{y})}{-A}{-B}{(-P_{3},-P_{1},P_{2})}{(M_{3},M_{1},-M_{2})}
  \MOOJointRow{\{C_{2\perp}\mathbin{\Vert} \sigma_{dd}\}}{(n_{x},-n_{z},-n_{y})}{-A}{-B}{(P_{3},-P_{1},-P_{2})}{(-M_{3},M_{1},M_{2})}
  \MOOJointRow{\{C_{2\perp}\mathbin{\Vert} \sigma_{de}\}}{(n_{z},n_{y},n_{x})}{-A}{-B}{(P_{1},P_{2},P_{3})}{(-M_{1},-M_{2},-M_{3})}
  \MOOJointRow{\{C_{2\perp}\mathbin{\Vert} S_{4y}^{+}\}}{(n_{z},-n_{y},-n_{x})}{-A}{-B}{(P_{1},-P_{2},-P_{3})}{(-M_{1},M_{2},M_{3})}
  \MOOJointRow{\{C_{2\perp}\mathbin{\Vert} \sigma_{dc}\}}{(-n_{z},n_{y},-n_{x})}{-A}{-B}{(-P_{1},P_{2},-P_{3})}{(M_{1},-M_{2},M_{3})}
  \MOOJointRow{\{C_{2\perp}\mathbin{\Vert} S_{4y}^{-}\}}{(-n_{z},-n_{y},n_{x})}{-A}{-B}{(-P_{1},-P_{2},P_{3})}{(M_{1},M_{2},-M_{3})}
}
\MOOJointEndTable

\MOOJointTable{Wyckoff MOOs and tensorial forms for \mbox{\texttt{215.2.1.1.L}}, \mbox{\texttt{215.2.1.2.L}}, \mbox{\texttt{217.2.1.1.L}}, \mbox{\texttt{217.2.1.2.L}}}{tab:magnetic-orientation-169,tab:moo-responses-169}
\MOOJointClass{6}{a}{\(G_{a}=\bigl\{\)\(\{E\mathbin{\Vert} E\}\),\allowbreak{} \(\{E\mathbin{\Vert} C_{2y}\}\),\allowbreak{} \(\{E\mathbin{\Vert} S_{4y}^{+}\}\),\allowbreak{} \(\{E\mathbin{\Vert} S_{4y}^{-}\}\),\allowbreak{} \(\{\Theta\mathbin{\Vert} E\}\),\allowbreak{} \(\{\Theta\mathbin{\Vert} C_{2y}\}\),\allowbreak{} \(\{\Theta\mathbin{\Vert} S_{4y}^{+}\}\),\allowbreak{} \(\{\Theta\mathbin{\Vert} S_{4y}^{-}\}\),\allowbreak{} \(\{C_{2\perp}\Theta\mathbin{\Vert} C_{2z}\}\),\allowbreak{} \(\{C_{2\perp}\Theta\mathbin{\Vert} C_{2x}\}\),\allowbreak{} \(\{C_{2\perp}\Theta\mathbin{\Vert} \sigma_{de}\}\),\allowbreak{} \(\{C_{2\perp}\Theta\mathbin{\Vert} \sigma_{dc}\}\),\allowbreak{} \(\{C_{2\perp}\mathbin{\Vert} C_{2z}\}\),\allowbreak{} \(\{C_{2\perp}\mathbin{\Vert} C_{2x}\}\),\allowbreak{} \(\{C_{2\perp}\mathbin{\Vert} \sigma_{de}\}\),\allowbreak{} \(\{C_{2\perp}\mathbin{\Vert} \sigma_{dc}\}\)\(\bigr\}\)}{
  \MOOJointRow{\{E\mathbin{\Vert} E\}}{(0,1,0)}{0}{0}{(0,0,0)}{(0,0,0)}
  \MOOJointRow{\{E\mathbin{\Vert} C_{2z}\}}{(0,-1,0)}{0}{0}{(0,0,0)}{(0,0,0)}
  \MOOJointRow{\{E\mathbin{\Vert} C_{31}^{+}\}}{(0,0,1)}{0}{0}{(0,0,0)}{(0,0,0)}
  \MOOJointRow{\{E\mathbin{\Vert} C_{34}^{+}\}}{(0,0,-1)}{0}{0}{(0,0,0)}{(0,0,0)}
  \MOOJointRow{\{E\mathbin{\Vert} C_{31}^{-}\}}{(1,0,0)}{0}{0}{(0,0,0)}{(0,0,0)}
  \MOOJointRow{\{E\mathbin{\Vert} C_{33}^{-}\}}{(-1,0,0)}{0}{0}{(0,0,0)}{(0,0,0)}
}
\MOOJointClass{8}{b}{\(G_{b}=\bigl\{\)\(\{E\mathbin{\Vert} E\}\),\allowbreak{} \(\{E\mathbin{\Vert} C_{31}^{+}\}\),\allowbreak{} \(\{E\mathbin{\Vert} C_{31}^{-}\}\),\allowbreak{} \(\{\Theta\mathbin{\Vert} E\}\),\allowbreak{} \(\{\Theta\mathbin{\Vert} C_{31}^{+}\}\),\allowbreak{} \(\{\Theta\mathbin{\Vert} C_{31}^{-}\}\),\allowbreak{} \(\{C_{2\perp}\Theta\mathbin{\Vert} \sigma_{db}\}\),\allowbreak{} \(\{C_{2\perp}\Theta\mathbin{\Vert} \sigma_{df}\}\),\allowbreak{} \(\{C_{2\perp}\Theta\mathbin{\Vert} \sigma_{de}\}\),\allowbreak{} \(\{C_{2\perp}\mathbin{\Vert} \sigma_{db}\}\),\allowbreak{} \(\{C_{2\perp}\mathbin{\Vert} \sigma_{df}\}\),\allowbreak{} \(\{C_{2\perp}\mathbin{\Vert} \sigma_{de}\}\)\(\bigr\}\)}{
  \MOOJointRow{\{E\mathbin{\Vert} E\}}{(1,1,1)}{0}{0}{(P_{1},P_{1},P_{1})}{(0,0,0)}
  \MOOJointRow{\{E\mathbin{\Vert} C_{2z}\}}{(-1,-1,1)}{0}{0}{(-P_{1},-P_{1},P_{1})}{(0,0,0)}
  \MOOJointRow{\{E\mathbin{\Vert} C_{2y}\}}{(-1,1,-1)}{0}{0}{(-P_{1},P_{1},-P_{1})}{(0,0,0)}
  \MOOJointRow{\{E\mathbin{\Vert} C_{2x}\}}{(1,-1,-1)}{0}{0}{(P_{1},-P_{1},-P_{1})}{(0,0,0)}
  \MOOJointRow{\{E\mathbin{\Vert} \sigma_{db}\}}{(-1,-1,-1)}{0}{0}{(P_{1},P_{1},P_{1})}{(0,0,0)}
  \MOOJointRow{\{E\mathbin{\Vert} \sigma_{da}\}}{(1,1,-1)}{0}{0}{(-P_{1},-P_{1},P_{1})}{(0,0,0)}
  \MOOJointRow{\{E\mathbin{\Vert} S_{4z}^{-}\}}{(-1,1,1)}{0}{0}{(P_{1},-P_{1},-P_{1})}{(0,0,0)}
  \MOOJointRow{\{E\mathbin{\Vert} S_{4z}^{+}\}}{(1,-1,1)}{0}{0}{(-P_{1},P_{1},-P_{1})}{(0,0,0)}
}
\MOOJointClass{12}{c}{\(G_{c}=\bigl\{\)\(\{E\mathbin{\Vert} E\}\),\allowbreak{} \(\{E\mathbin{\Vert} \sigma_{dc}\}\),\allowbreak{} \(\{\Theta\mathbin{\Vert} E\}\),\allowbreak{} \(\{\Theta\mathbin{\Vert} \sigma_{dc}\}\),\allowbreak{} \(\{C_{2\perp}\Theta\mathbin{\Vert} C_{2y}\}\),\allowbreak{} \(\{C_{2\perp}\Theta\mathbin{\Vert} \sigma_{de}\}\),\allowbreak{} \(\{C_{2\perp}\mathbin{\Vert} C_{2y}\}\),\allowbreak{} \(\{C_{2\perp}\mathbin{\Vert} \sigma_{de}\}\)\(\bigr\}\)}{
  \MOOJointRow{\{E\mathbin{\Vert} E\}}{(1,0,1)}{0}{0}{(0,P_{1},0)}{(0,0,0)}
  \MOOJointRow{\{E\mathbin{\Vert} C_{2z}\}}{(-1,0,1)}{0}{0}{(0,-P_{1},0)}{(0,0,0)}
  \MOOJointRow{\{E\mathbin{\Vert} C_{2y}\}}{(-1,0,-1)}{0}{0}{(0,P_{1},0)}{(0,0,0)}
  \MOOJointRow{\{E\mathbin{\Vert} C_{2x}\}}{(1,0,-1)}{0}{0}{(0,-P_{1},0)}{(0,0,0)}
  \MOOJointRow{\{E\mathbin{\Vert} C_{31}^{+}\}}{(1,1,0)}{0}{0}{(0,0,P_{1})}{(0,0,0)}
  \MOOJointRow{\{E\mathbin{\Vert} C_{34}^{+}\}}{(1,-1,0)}{0}{0}{(0,0,-P_{1})}{(0,0,0)}
  \MOOJointRow{\{E\mathbin{\Vert} C_{33}^{+}\}}{(-1,-1,0)}{0}{0}{(0,0,P_{1})}{(0,0,0)}
  \MOOJointRow{\{E\mathbin{\Vert} C_{32}^{+}\}}{(-1,1,0)}{0}{0}{(0,0,-P_{1})}{(0,0,0)}
  \MOOJointRow{\{E\mathbin{\Vert} C_{31}^{-}\}}{(0,1,1)}{0}{0}{(P_{1},0,0)}{(0,0,0)}
  \MOOJointRow{\{E\mathbin{\Vert} C_{33}^{-}\}}{(0,1,-1)}{0}{0}{(-P_{1},0,0)}{(0,0,0)}
  \MOOJointRow{\{E\mathbin{\Vert} C_{32}^{-}\}}{(0,-1,-1)}{0}{0}{(P_{1},0,0)}{(0,0,0)}
  \MOOJointRow{\{E\mathbin{\Vert} C_{34}^{-}\}}{(0,-1,1)}{0}{0}{(-P_{1},0,0)}{(0,0,0)}
}
\MOOJointClass{24}{d}{\(G_{d}=\bigl\{\)\(\{E\mathbin{\Vert} E\}\),\allowbreak{} \(\{\Theta\mathbin{\Vert} E\}\),\allowbreak{} \(\{C_{2\perp}\Theta\mathbin{\Vert} C_{2y}\}\),\allowbreak{} \(\{C_{2\perp}\mathbin{\Vert} C_{2y}\}\)\(\bigr\}\)}{
  \MOOJointRow{\{E\mathbin{\Vert} E\}}{(n_{x},0,n_{z})}{A}{0}{(0,P_{1},0)}{(0,0,0)}
  \MOOJointRow{\{E\mathbin{\Vert} C_{2z}\}}{(-n_{x},0,n_{z})}{A}{0}{(0,-P_{1},0)}{(0,0,0)}
  \MOOJointRow{\{E\mathbin{\Vert} C_{2y}\}}{(-n_{x},0,-n_{z})}{A}{0}{(0,P_{1},0)}{(0,0,0)}
  \MOOJointRow{\{E\mathbin{\Vert} C_{2x}\}}{(n_{x},0,-n_{z})}{A}{0}{(0,-P_{1},0)}{(0,0,0)}
  \MOOJointRow{\{E\mathbin{\Vert} C_{31}^{+}\}}{(n_{z},n_{x},0)}{A}{0}{(0,0,P_{1})}{(0,0,0)}
  \MOOJointRow{\{E\mathbin{\Vert} C_{34}^{+}\}}{(n_{z},-n_{x},0)}{A}{0}{(0,0,-P_{1})}{(0,0,0)}
  \MOOJointRow{\{E\mathbin{\Vert} C_{33}^{+}\}}{(-n_{z},-n_{x},0)}{A}{0}{(0,0,P_{1})}{(0,0,0)}
  \MOOJointRow{\{E\mathbin{\Vert} C_{32}^{+}\}}{(-n_{z},n_{x},0)}{A}{0}{(0,0,-P_{1})}{(0,0,0)}
  \MOOJointRow{\{E\mathbin{\Vert} C_{31}^{-}\}}{(0,n_{z},n_{x})}{A}{0}{(P_{1},0,0)}{(0,0,0)}
  \MOOJointRow{\{E\mathbin{\Vert} C_{33}^{-}\}}{(0,n_{z},-n_{x})}{A}{0}{(-P_{1},0,0)}{(0,0,0)}
  \MOOJointRow{\{E\mathbin{\Vert} C_{32}^{-}\}}{(0,-n_{z},-n_{x})}{A}{0}{(P_{1},0,0)}{(0,0,0)}
  \MOOJointRow{\{E\mathbin{\Vert} C_{34}^{-}\}}{(0,-n_{z},n_{x})}{A}{0}{(-P_{1},0,0)}{(0,0,0)}
  \MOOJointRow{\{E\mathbin{\Vert} \sigma_{db}\}}{(0,-n_{x},-n_{z})}{-A}{0}{(P_{1},0,0)}{(0,0,0)}
  \MOOJointRow{\{E\mathbin{\Vert} \sigma_{da}\}}{(0,n_{x},-n_{z})}{-A}{0}{(-P_{1},0,0)}{(0,0,0)}
  \MOOJointRow{\{E\mathbin{\Vert} S_{4z}^{-}\}}{(0,n_{x},n_{z})}{-A}{0}{(P_{1},0,0)}{(0,0,0)}
  \MOOJointRow{\{E\mathbin{\Vert} S_{4z}^{+}\}}{(0,-n_{x},n_{z})}{-A}{0}{(-P_{1},0,0)}{(0,0,0)}
  \MOOJointRow{\{E\mathbin{\Vert} \sigma_{df}\}}{(-n_{x},-n_{z},0)}{-A}{0}{(0,0,P_{1})}{(0,0,0)}
  \MOOJointRow{\{E\mathbin{\Vert} S_{4x}^{-}\}}{(n_{x},-n_{z},0)}{-A}{0}{(0,0,-P_{1})}{(0,0,0)}
  \MOOJointRow{\{E\mathbin{\Vert} S_{4x}^{+}\}}{(n_{x},n_{z},0)}{-A}{0}{(0,0,P_{1})}{(0,0,0)}
  \MOOJointRow{\{E\mathbin{\Vert} \sigma_{dd}\}}{(-n_{x},n_{z},0)}{-A}{0}{(0,0,-P_{1})}{(0,0,0)}
  \MOOJointRow{\{E\mathbin{\Vert} \sigma_{de}\}}{(-n_{z},0,-n_{x})}{-A}{0}{(0,P_{1},0)}{(0,0,0)}
  \MOOJointRow{\{E\mathbin{\Vert} S_{4y}^{+}\}}{(-n_{z},0,n_{x})}{-A}{0}{(0,-P_{1},0)}{(0,0,0)}
  \MOOJointRow{\{E\mathbin{\Vert} \sigma_{dc}\}}{(n_{z},0,n_{x})}{-A}{0}{(0,P_{1},0)}{(0,0,0)}
  \MOOJointRow{\{E\mathbin{\Vert} S_{4y}^{-}\}}{(n_{z},0,-n_{x})}{-A}{0}{(0,-P_{1},0)}{(0,0,0)}
}
\MOOJointClass{24}{e}{\(G_{e}=\bigl\{\)\(\{E\mathbin{\Vert} E\}\),\allowbreak{} \(\{\Theta\mathbin{\Vert} E\}\),\allowbreak{} \(\{C_{2\perp}\Theta\mathbin{\Vert} \sigma_{dc}\}\),\allowbreak{} \(\{C_{2\perp}\mathbin{\Vert} \sigma_{dc}\}\)\(\bigr\}\)}{
  \MOOJointRow{\{E\mathbin{\Vert} E\}}{(n_{x},n_{y},-n_{x})}{0}{0}{(-P_{1},P_{2},P_{1})}{(0,0,0)}
  \MOOJointRow{\{E\mathbin{\Vert} C_{2z}\}}{(-n_{x},-n_{y},-n_{x})}{0}{0}{(P_{1},-P_{2},P_{1})}{(0,0,0)}
  \MOOJointRow{\{E\mathbin{\Vert} C_{2y}\}}{(-n_{x},n_{y},n_{x})}{0}{0}{(P_{1},P_{2},-P_{1})}{(0,0,0)}
  \MOOJointRow{\{E\mathbin{\Vert} C_{2x}\}}{(n_{x},-n_{y},n_{x})}{0}{0}{(-P_{1},-P_{2},-P_{1})}{(0,0,0)}
  \MOOJointRow{\{E\mathbin{\Vert} C_{31}^{+}\}}{(-n_{x},n_{x},n_{y})}{0}{0}{(P_{1},-P_{1},P_{2})}{(0,0,0)}
  \MOOJointRow{\{E\mathbin{\Vert} C_{34}^{+}\}}{(-n_{x},-n_{x},-n_{y})}{0}{0}{(P_{1},P_{1},-P_{2})}{(0,0,0)}
  \MOOJointRow{\{E\mathbin{\Vert} C_{33}^{+}\}}{(n_{x},-n_{x},n_{y})}{0}{0}{(-P_{1},P_{1},P_{2})}{(0,0,0)}
  \MOOJointRow{\{E\mathbin{\Vert} C_{32}^{+}\}}{(n_{x},n_{x},-n_{y})}{0}{0}{(-P_{1},-P_{1},-P_{2})}{(0,0,0)}
  \MOOJointRow{\{E\mathbin{\Vert} C_{31}^{-}\}}{(n_{y},-n_{x},n_{x})}{0}{0}{(P_{2},P_{1},-P_{1})}{(0,0,0)}
  \MOOJointRow{\{E\mathbin{\Vert} C_{33}^{-}\}}{(-n_{y},-n_{x},-n_{x})}{0}{0}{(-P_{2},P_{1},P_{1})}{(0,0,0)}
  \MOOJointRow{\{E\mathbin{\Vert} C_{32}^{-}\}}{(n_{y},n_{x},-n_{x})}{0}{0}{(P_{2},-P_{1},P_{1})}{(0,0,0)}
  \MOOJointRow{\{E\mathbin{\Vert} C_{34}^{-}\}}{(-n_{y},n_{x},n_{x})}{0}{0}{(-P_{2},-P_{1},-P_{1})}{(0,0,0)}
  \MOOJointRow{\{E\mathbin{\Vert} \sigma_{db}\}}{(-n_{y},-n_{x},n_{x})}{0}{0}{(P_{2},-P_{1},P_{1})}{(0,0,0)}
  \MOOJointRow{\{E\mathbin{\Vert} \sigma_{da}\}}{(n_{y},n_{x},n_{x})}{0}{0}{(-P_{2},P_{1},P_{1})}{(0,0,0)}
  \MOOJointRow{\{E\mathbin{\Vert} S_{4z}^{-}\}}{(-n_{y},n_{x},-n_{x})}{0}{0}{(P_{2},P_{1},-P_{1})}{(0,0,0)}
  \MOOJointRow{\{E\mathbin{\Vert} S_{4z}^{+}\}}{(n_{y},-n_{x},-n_{x})}{0}{0}{(-P_{2},-P_{1},-P_{1})}{(0,0,0)}
  \MOOJointRow{\{E\mathbin{\Vert} \sigma_{df}\}}{(-n_{x},n_{x},-n_{y})}{0}{0}{(-P_{1},P_{1},P_{2})}{(0,0,0)}
  \MOOJointRow{\{E\mathbin{\Vert} S_{4x}^{-}\}}{(n_{x},n_{x},n_{y})}{0}{0}{(P_{1},P_{1},-P_{2})}{(0,0,0)}
  \MOOJointRow{\{E\mathbin{\Vert} S_{4x}^{+}\}}{(n_{x},-n_{x},-n_{y})}{0}{0}{(P_{1},-P_{1},P_{2})}{(0,0,0)}
  \MOOJointRow{\{E\mathbin{\Vert} \sigma_{dd}\}}{(-n_{x},-n_{x},n_{y})}{0}{0}{(-P_{1},-P_{1},-P_{2})}{(0,0,0)}
  \MOOJointRow{\{E\mathbin{\Vert} \sigma_{de}\}}{(n_{x},-n_{y},-n_{x})}{0}{0}{(P_{1},P_{2},-P_{1})}{(0,0,0)}
  \MOOJointRow{\{E\mathbin{\Vert} S_{4y}^{+}\}}{(n_{x},n_{y},n_{x})}{0}{0}{(P_{1},-P_{2},P_{1})}{(0,0,0)}
  \MOOJointRow{\{E\mathbin{\Vert} \sigma_{dc}\}}{(-n_{x},-n_{y},n_{x})}{0}{0}{(-P_{1},P_{2},P_{1})}{(0,0,0)}
  \MOOJointRow{\{E\mathbin{\Vert} S_{4y}^{-}\}}{(-n_{x},n_{y},-n_{x})}{0}{0}{(-P_{1},-P_{2},-P_{1})}{(0,0,0)}
}
\MOOJointClass{48}{f}{\(G_{f}=\bigl\{\)\(\{E\mathbin{\Vert} E\}\),\allowbreak{} \(\{\Theta\mathbin{\Vert} E\}\)\(\bigr\}\)}{
  \MOOJointRow{\{E\mathbin{\Vert} E\}}{(n_{x},n_{y},n_{z})}{A}{0}{(P_{3},P_{2},P_{1})}{(0,0,0)}
  \MOOJointRow{\{E\mathbin{\Vert} C_{2z}\}}{(-n_{x},-n_{y},n_{z})}{A}{0}{(-P_{3},-P_{2},P_{1})}{(0,0,0)}
  \MOOJointRow{\{E\mathbin{\Vert} C_{2y}\}}{(-n_{x},n_{y},-n_{z})}{A}{0}{(-P_{3},P_{2},-P_{1})}{(0,0,0)}
  \MOOJointRow{\{E\mathbin{\Vert} C_{2x}\}}{(n_{x},-n_{y},-n_{z})}{A}{0}{(P_{3},-P_{2},-P_{1})}{(0,0,0)}
  \MOOJointRow{\{E\mathbin{\Vert} C_{31}^{+}\}}{(n_{z},n_{x},n_{y})}{A}{0}{(P_{1},P_{3},P_{2})}{(0,0,0)}
  \MOOJointRow{\{E\mathbin{\Vert} C_{34}^{+}\}}{(n_{z},-n_{x},-n_{y})}{A}{0}{(P_{1},-P_{3},-P_{2})}{(0,0,0)}
  \MOOJointRow{\{E\mathbin{\Vert} C_{33}^{+}\}}{(-n_{z},-n_{x},n_{y})}{A}{0}{(-P_{1},-P_{3},P_{2})}{(0,0,0)}
  \MOOJointRow{\{E\mathbin{\Vert} C_{32}^{+}\}}{(-n_{z},n_{x},-n_{y})}{A}{0}{(-P_{1},P_{3},-P_{2})}{(0,0,0)}
  \MOOJointRow{\{E\mathbin{\Vert} C_{31}^{-}\}}{(n_{y},n_{z},n_{x})}{A}{0}{(P_{2},P_{1},P_{3})}{(0,0,0)}
  \MOOJointRow{\{E\mathbin{\Vert} C_{33}^{-}\}}{(-n_{y},n_{z},-n_{x})}{A}{0}{(-P_{2},P_{1},-P_{3})}{(0,0,0)}
  \MOOJointRow{\{E\mathbin{\Vert} C_{32}^{-}\}}{(n_{y},-n_{z},-n_{x})}{A}{0}{(P_{2},-P_{1},-P_{3})}{(0,0,0)}
  \MOOJointRow{\{E\mathbin{\Vert} C_{34}^{-}\}}{(-n_{y},-n_{z},n_{x})}{A}{0}{(-P_{2},-P_{1},P_{3})}{(0,0,0)}
  \MOOJointRow{\{E\mathbin{\Vert} \sigma_{db}\}}{(-n_{y},-n_{x},-n_{z})}{-A}{0}{(P_{2},P_{3},P_{1})}{(0,0,0)}
  \MOOJointRow{\{E\mathbin{\Vert} \sigma_{da}\}}{(n_{y},n_{x},-n_{z})}{-A}{0}{(-P_{2},-P_{3},P_{1})}{(0,0,0)}
  \MOOJointRow{\{E\mathbin{\Vert} S_{4z}^{-}\}}{(-n_{y},n_{x},n_{z})}{-A}{0}{(P_{2},-P_{3},-P_{1})}{(0,0,0)}
  \MOOJointRow{\{E\mathbin{\Vert} S_{4z}^{+}\}}{(n_{y},-n_{x},n_{z})}{-A}{0}{(-P_{2},P_{3},-P_{1})}{(0,0,0)}
  \MOOJointRow{\{E\mathbin{\Vert} \sigma_{df}\}}{(-n_{x},-n_{z},-n_{y})}{-A}{0}{(P_{3},P_{1},P_{2})}{(0,0,0)}
  \MOOJointRow{\{E\mathbin{\Vert} S_{4x}^{-}\}}{(n_{x},-n_{z},n_{y})}{-A}{0}{(-P_{3},P_{1},-P_{2})}{(0,0,0)}
  \MOOJointRow{\{E\mathbin{\Vert} S_{4x}^{+}\}}{(n_{x},n_{z},-n_{y})}{-A}{0}{(-P_{3},-P_{1},P_{2})}{(0,0,0)}
  \MOOJointRow{\{E\mathbin{\Vert} \sigma_{dd}\}}{(-n_{x},n_{z},n_{y})}{-A}{0}{(P_{3},-P_{1},-P_{2})}{(0,0,0)}
  \MOOJointRow{\{E\mathbin{\Vert} \sigma_{de}\}}{(-n_{z},-n_{y},-n_{x})}{-A}{0}{(P_{1},P_{2},P_{3})}{(0,0,0)}
  \MOOJointRow{\{E\mathbin{\Vert} S_{4y}^{+}\}}{(-n_{z},n_{y},n_{x})}{-A}{0}{(P_{1},-P_{2},-P_{3})}{(0,0,0)}
  \MOOJointRow{\{E\mathbin{\Vert} \sigma_{dc}\}}{(n_{z},-n_{y},n_{x})}{-A}{0}{(-P_{1},P_{2},-P_{3})}{(0,0,0)}
  \MOOJointRow{\{E\mathbin{\Vert} S_{4y}^{-}\}}{(n_{z},n_{y},-n_{x})}{-A}{0}{(-P_{1},-P_{2},P_{3})}{(0,0,0)}
  \MOOJointRow{\{C_{2\perp}\Theta\mathbin{\Vert} E\}}{(-n_{x},-n_{y},-n_{z})}{A}{0}{(P_{3},P_{2},P_{1})}{(0,0,0)}
  \MOOJointRow{\{C_{2\perp}\Theta\mathbin{\Vert} C_{2z}\}}{(n_{x},n_{y},-n_{z})}{A}{0}{(-P_{3},-P_{2},P_{1})}{(0,0,0)}
  \MOOJointRow{\{C_{2\perp}\Theta\mathbin{\Vert} C_{2y}\}}{(n_{x},-n_{y},n_{z})}{A}{0}{(-P_{3},P_{2},-P_{1})}{(0,0,0)}
  \MOOJointRow{\{C_{2\perp}\Theta\mathbin{\Vert} C_{2x}\}}{(-n_{x},n_{y},n_{z})}{A}{0}{(P_{3},-P_{2},-P_{1})}{(0,0,0)}
  \MOOJointRow{\{C_{2\perp}\Theta\mathbin{\Vert} C_{31}^{+}\}}{(-n_{z},-n_{x},-n_{y})}{A}{0}{(P_{1},P_{3},P_{2})}{(0,0,0)}
  \MOOJointRow{\{C_{2\perp}\Theta\mathbin{\Vert} C_{34}^{+}\}}{(-n_{z},n_{x},n_{y})}{A}{0}{(P_{1},-P_{3},-P_{2})}{(0,0,0)}
  \MOOJointRow{\{C_{2\perp}\Theta\mathbin{\Vert} C_{33}^{+}\}}{(n_{z},n_{x},-n_{y})}{A}{0}{(-P_{1},-P_{3},P_{2})}{(0,0,0)}
  \MOOJointRow{\{C_{2\perp}\Theta\mathbin{\Vert} C_{32}^{+}\}}{(n_{z},-n_{x},n_{y})}{A}{0}{(-P_{1},P_{3},-P_{2})}{(0,0,0)}
  \MOOJointRow{\{C_{2\perp}\Theta\mathbin{\Vert} C_{31}^{-}\}}{(-n_{y},-n_{z},-n_{x})}{A}{0}{(P_{2},P_{1},P_{3})}{(0,0,0)}
  \MOOJointRow{\{C_{2\perp}\Theta\mathbin{\Vert} C_{33}^{-}\}}{(n_{y},-n_{z},n_{x})}{A}{0}{(-P_{2},P_{1},-P_{3})}{(0,0,0)}
  \MOOJointRow{\{C_{2\perp}\Theta\mathbin{\Vert} C_{32}^{-}\}}{(-n_{y},n_{z},n_{x})}{A}{0}{(P_{2},-P_{1},-P_{3})}{(0,0,0)}
  \MOOJointRow{\{C_{2\perp}\Theta\mathbin{\Vert} C_{34}^{-}\}}{(n_{y},n_{z},-n_{x})}{A}{0}{(-P_{2},-P_{1},P_{3})}{(0,0,0)}
  \MOOJointRow{\{C_{2\perp}\Theta\mathbin{\Vert} \sigma_{db}\}}{(n_{y},n_{x},n_{z})}{-A}{0}{(P_{2},P_{3},P_{1})}{(0,0,0)}
  \MOOJointRow{\{C_{2\perp}\Theta\mathbin{\Vert} \sigma_{da}\}}{(-n_{y},-n_{x},n_{z})}{-A}{0}{(-P_{2},-P_{3},P_{1})}{(0,0,0)}
  \MOOJointRow{\{C_{2\perp}\Theta\mathbin{\Vert} S_{4z}^{-}\}}{(n_{y},-n_{x},-n_{z})}{-A}{0}{(P_{2},-P_{3},-P_{1})}{(0,0,0)}
  \MOOJointRow{\{C_{2\perp}\Theta\mathbin{\Vert} S_{4z}^{+}\}}{(-n_{y},n_{x},-n_{z})}{-A}{0}{(-P_{2},P_{3},-P_{1})}{(0,0,0)}
  \MOOJointRow{\{C_{2\perp}\Theta\mathbin{\Vert} \sigma_{df}\}}{(n_{x},n_{z},n_{y})}{-A}{0}{(P_{3},P_{1},P_{2})}{(0,0,0)}
  \MOOJointRow{\{C_{2\perp}\Theta\mathbin{\Vert} S_{4x}^{-}\}}{(-n_{x},n_{z},-n_{y})}{-A}{0}{(-P_{3},P_{1},-P_{2})}{(0,0,0)}
  \MOOJointRow{\{C_{2\perp}\Theta\mathbin{\Vert} S_{4x}^{+}\}}{(-n_{x},-n_{z},n_{y})}{-A}{0}{(-P_{3},-P_{1},P_{2})}{(0,0,0)}
  \MOOJointRow{\{C_{2\perp}\Theta\mathbin{\Vert} \sigma_{dd}\}}{(n_{x},-n_{z},-n_{y})}{-A}{0}{(P_{3},-P_{1},-P_{2})}{(0,0,0)}
  \MOOJointRow{\{C_{2\perp}\Theta\mathbin{\Vert} \sigma_{de}\}}{(n_{z},n_{y},n_{x})}{-A}{0}{(P_{1},P_{2},P_{3})}{(0,0,0)}
  \MOOJointRow{\{C_{2\perp}\Theta\mathbin{\Vert} S_{4y}^{+}\}}{(n_{z},-n_{y},-n_{x})}{-A}{0}{(P_{1},-P_{2},-P_{3})}{(0,0,0)}
  \MOOJointRow{\{C_{2\perp}\Theta\mathbin{\Vert} \sigma_{dc}\}}{(-n_{z},n_{y},-n_{x})}{-A}{0}{(-P_{1},P_{2},-P_{3})}{(0,0,0)}
  \MOOJointRow{\{C_{2\perp}\Theta\mathbin{\Vert} S_{4y}^{-}\}}{(-n_{z},-n_{y},n_{x})}{-A}{0}{(-P_{1},-P_{2},P_{3})}{(0,0,0)}
}
\MOOJointEndTable

\MOOJointTable{Wyckoff MOOs and tensorial forms for \mbox{\texttt{221.1.1.1.L}}, \mbox{\texttt{222.1.1.1.L}}, \mbox{\texttt{223.1.1.1.L}}, \mbox{\texttt{224.1.1.1.L}}, \mbox{\texttt{225.1.1.1.L}}, \mbox{\texttt{226.1.1.1.L}}, \mbox{\texttt{227.1.1.1.L}}, \mbox{\texttt{228.1.1.1.L}}, \mbox{\texttt{229.1.1.1.L}}, \mbox{\texttt{230.1.1.1.L}}}{tab:magnetic-orientation-170,tab:moo-responses-170}
\MOOJointClass{6}{a}{\(G_{a}=\bigl\{\)\(\{E\mathbin{\Vert} E\}\),\allowbreak{} \(\{E\mathbin{\Vert} C_{2y}\}\),\allowbreak{} \(\{E\mathbin{\Vert} C_{4y}^{+}\}\),\allowbreak{} \(\{E\mathbin{\Vert} C_{4y}^{-}\}\),\allowbreak{} \(\{E\mathbin{\Vert} I\}\),\allowbreak{} \(\{E\mathbin{\Vert} \sigma_{y}\}\),\allowbreak{} \(\{E\mathbin{\Vert} S_{4y}^{-}\}\),\allowbreak{} \(\{E\mathbin{\Vert} S_{4y}^{+}\}\),\allowbreak{} \(\{C_{2\perp}\Theta\mathbin{\Vert} C_{2z}\}\),\allowbreak{} \(\{C_{2\perp}\Theta\mathbin{\Vert} C_{2x}\}\),\allowbreak{} \(\{C_{2\perp}\Theta\mathbin{\Vert} C_{2c}\}\),\allowbreak{} \(\{C_{2\perp}\Theta\mathbin{\Vert} C_{2e}\}\),\allowbreak{} \(\{C_{2\perp}\Theta\mathbin{\Vert} \sigma_{z}\}\),\allowbreak{} \(\{C_{2\perp}\Theta\mathbin{\Vert} \sigma_{x}\}\),\allowbreak{} \(\{C_{2\perp}\Theta\mathbin{\Vert} \sigma_{dc}\}\),\allowbreak{} \(\{C_{2\perp}\Theta\mathbin{\Vert} \sigma_{de}\}\)\(\bigr\}\)}{
  \MOOJointRow{\{E\mathbin{\Vert} E\}}{(0,1,0)}{0}{0}{(0,0,0)}{(0,M_{1},0)}
  \MOOJointRow{\{E\mathbin{\Vert} C_{2z}\}}{(0,-1,0)}{0}{0}{(0,0,0)}{(0,-M_{1},0)}
  \MOOJointRow{\{E\mathbin{\Vert} C_{31}^{+}\}}{(0,0,1)}{0}{0}{(0,0,0)}{(0,0,M_{1})}
  \MOOJointRow{\{E\mathbin{\Vert} C_{34}^{+}\}}{(0,0,-1)}{0}{0}{(0,0,0)}{(0,0,-M_{1})}
  \MOOJointRow{\{E\mathbin{\Vert} C_{31}^{-}\}}{(1,0,0)}{0}{0}{(0,0,0)}{(M_{1},0,0)}
  \MOOJointRow{\{E\mathbin{\Vert} C_{33}^{-}\}}{(-1,0,0)}{0}{0}{(0,0,0)}{(-M_{1},0,0)}
}
\MOOJointClass{8}{b}{\(G_{b}=\bigl\{\)\(\{E\mathbin{\Vert} E\}\),\allowbreak{} \(\{E\mathbin{\Vert} C_{34}^{+}\}\),\allowbreak{} \(\{E\mathbin{\Vert} C_{34}^{-}\}\),\allowbreak{} \(\{E\mathbin{\Vert} I\}\),\allowbreak{} \(\{E\mathbin{\Vert} S_{64}^{-}\}\),\allowbreak{} \(\{E\mathbin{\Vert} S_{64}^{+}\}\),\allowbreak{} \(\{C_{2\perp}\Theta\mathbin{\Vert} C_{2a}\}\),\allowbreak{} \(\{C_{2\perp}\Theta\mathbin{\Vert} C_{2d}\}\),\allowbreak{} \(\{C_{2\perp}\Theta\mathbin{\Vert} C_{2e}\}\),\allowbreak{} \(\{C_{2\perp}\Theta\mathbin{\Vert} \sigma_{da}\}\),\allowbreak{} \(\{C_{2\perp}\Theta\mathbin{\Vert} \sigma_{dd}\}\),\allowbreak{} \(\{C_{2\perp}\Theta\mathbin{\Vert} \sigma_{de}\}\)\(\bigr\}\)}{
  \MOOJointRow{\{E\mathbin{\Vert} E\}}{(1,-1,1)}{0}{0}{(0,0,0)}{(M_{1},-M_{1},M_{1})}
  \MOOJointRow{\{E\mathbin{\Vert} C_{2z}\}}{(-1,1,1)}{0}{0}{(0,0,0)}{(-M_{1},M_{1},M_{1})}
  \MOOJointRow{\{E\mathbin{\Vert} C_{2y}\}}{(-1,-1,-1)}{0}{0}{(0,0,0)}{(-M_{1},-M_{1},-M_{1})}
  \MOOJointRow{\{E\mathbin{\Vert} C_{2x}\}}{(1,1,-1)}{0}{0}{(0,0,0)}{(M_{1},M_{1},-M_{1})}
  \MOOJointRow{\{E\mathbin{\Vert} C_{2a}\}}{(-1,1,-1)}{0}{0}{(0,0,0)}{(-M_{1},M_{1},-M_{1})}
  \MOOJointRow{\{E\mathbin{\Vert} C_{2b}\}}{(1,-1,-1)}{0}{0}{(0,0,0)}{(M_{1},-M_{1},-M_{1})}
  \MOOJointRow{\{E\mathbin{\Vert} C_{4z}^{-}\}}{(-1,-1,1)}{0}{0}{(0,0,0)}{(-M_{1},-M_{1},M_{1})}
  \MOOJointRow{\{E\mathbin{\Vert} C_{4z}^{+}\}}{(1,1,1)}{0}{0}{(0,0,0)}{(M_{1},M_{1},M_{1})}
}
\MOOJointClass{12}{c}{\(G_{c}=\bigl\{\)\(\{E\mathbin{\Vert} E\}\),\allowbreak{} \(\{E\mathbin{\Vert} C_{2c}\}\),\allowbreak{} \(\{E\mathbin{\Vert} I\}\),\allowbreak{} \(\{E\mathbin{\Vert} \sigma_{dc}\}\),\allowbreak{} \(\{C_{2\perp}\Theta\mathbin{\Vert} C_{2y}\}\),\allowbreak{} \(\{C_{2\perp}\Theta\mathbin{\Vert} C_{2e}\}\),\allowbreak{} \(\{C_{2\perp}\Theta\mathbin{\Vert} \sigma_{y}\}\),\allowbreak{} \(\{C_{2\perp}\Theta\mathbin{\Vert} \sigma_{de}\}\)\(\bigr\}\)}{
  \MOOJointRow{\{E\mathbin{\Vert} E\}}{(1,0,1)}{0}{0}{(0,0,0)}{(M_{1},0,M_{1})}
  \MOOJointRow{\{E\mathbin{\Vert} C_{2z}\}}{(-1,0,1)}{0}{0}{(0,0,0)}{(-M_{1},0,M_{1})}
  \MOOJointRow{\{E\mathbin{\Vert} C_{2y}\}}{(-1,0,-1)}{0}{0}{(0,0,0)}{(-M_{1},0,-M_{1})}
  \MOOJointRow{\{E\mathbin{\Vert} C_{2x}\}}{(1,0,-1)}{0}{0}{(0,0,0)}{(M_{1},0,-M_{1})}
  \MOOJointRow{\{E\mathbin{\Vert} C_{31}^{+}\}}{(1,1,0)}{0}{0}{(0,0,0)}{(M_{1},M_{1},0)}
  \MOOJointRow{\{E\mathbin{\Vert} C_{34}^{+}\}}{(1,-1,0)}{0}{0}{(0,0,0)}{(M_{1},-M_{1},0)}
  \MOOJointRow{\{E\mathbin{\Vert} C_{33}^{+}\}}{(-1,-1,0)}{0}{0}{(0,0,0)}{(-M_{1},-M_{1},0)}
  \MOOJointRow{\{E\mathbin{\Vert} C_{32}^{+}\}}{(-1,1,0)}{0}{0}{(0,0,0)}{(-M_{1},M_{1},0)}
  \MOOJointRow{\{E\mathbin{\Vert} C_{31}^{-}\}}{(0,1,1)}{0}{0}{(0,0,0)}{(0,M_{1},M_{1})}
  \MOOJointRow{\{E\mathbin{\Vert} C_{33}^{-}\}}{(0,1,-1)}{0}{0}{(0,0,0)}{(0,M_{1},-M_{1})}
  \MOOJointRow{\{E\mathbin{\Vert} C_{32}^{-}\}}{(0,-1,-1)}{0}{0}{(0,0,0)}{(0,-M_{1},-M_{1})}
  \MOOJointRow{\{E\mathbin{\Vert} C_{34}^{-}\}}{(0,-1,1)}{0}{0}{(0,0,0)}{(0,-M_{1},M_{1})}
}
\MOOJointClass{24}{d}{\(G_{d}=\bigl\{\)\(\{E\mathbin{\Vert} E\}\),\allowbreak{} \(\{E\mathbin{\Vert} I\}\),\allowbreak{} \(\{C_{2\perp}\Theta\mathbin{\Vert} C_{2y}\}\),\allowbreak{} \(\{C_{2\perp}\Theta\mathbin{\Vert} \sigma_{y}\}\)\(\bigr\}\)}{
  \MOOJointRow{\{E\mathbin{\Vert} E\}}{(n_{x},0,n_{z})}{0}{0}{(0,0,0)}{(M_{2},0,M_{1})}
  \MOOJointRow{\{E\mathbin{\Vert} C_{2z}\}}{(-n_{x},0,n_{z})}{0}{0}{(0,0,0)}{(-M_{2},0,M_{1})}
  \MOOJointRow{\{E\mathbin{\Vert} C_{2y}\}}{(-n_{x},0,-n_{z})}{0}{0}{(0,0,0)}{(-M_{2},0,-M_{1})}
  \MOOJointRow{\{E\mathbin{\Vert} C_{2x}\}}{(n_{x},0,-n_{z})}{0}{0}{(0,0,0)}{(M_{2},0,-M_{1})}
  \MOOJointRow{\{E\mathbin{\Vert} C_{31}^{+}\}}{(n_{z},n_{x},0)}{0}{0}{(0,0,0)}{(M_{1},M_{2},0)}
  \MOOJointRow{\{E\mathbin{\Vert} C_{34}^{+}\}}{(n_{z},-n_{x},0)}{0}{0}{(0,0,0)}{(M_{1},-M_{2},0)}
  \MOOJointRow{\{E\mathbin{\Vert} C_{33}^{+}\}}{(-n_{z},-n_{x},0)}{0}{0}{(0,0,0)}{(-M_{1},-M_{2},0)}
  \MOOJointRow{\{E\mathbin{\Vert} C_{32}^{+}\}}{(-n_{z},n_{x},0)}{0}{0}{(0,0,0)}{(-M_{1},M_{2},0)}
  \MOOJointRow{\{E\mathbin{\Vert} C_{31}^{-}\}}{(0,n_{z},n_{x})}{0}{0}{(0,0,0)}{(0,M_{1},M_{2})}
  \MOOJointRow{\{E\mathbin{\Vert} C_{33}^{-}\}}{(0,n_{z},-n_{x})}{0}{0}{(0,0,0)}{(0,M_{1},-M_{2})}
  \MOOJointRow{\{E\mathbin{\Vert} C_{32}^{-}\}}{(0,-n_{z},-n_{x})}{0}{0}{(0,0,0)}{(0,-M_{1},-M_{2})}
  \MOOJointRow{\{E\mathbin{\Vert} C_{34}^{-}\}}{(0,-n_{z},n_{x})}{0}{0}{(0,0,0)}{(0,-M_{1},M_{2})}
  \MOOJointRow{\{E\mathbin{\Vert} C_{2a}\}}{(0,n_{x},-n_{z})}{0}{0}{(0,0,0)}{(0,M_{2},-M_{1})}
  \MOOJointRow{\{E\mathbin{\Vert} C_{2b}\}}{(0,-n_{x},-n_{z})}{0}{0}{(0,0,0)}{(0,-M_{2},-M_{1})}
  \MOOJointRow{\{E\mathbin{\Vert} C_{4z}^{-}\}}{(0,-n_{x},n_{z})}{0}{0}{(0,0,0)}{(0,-M_{2},M_{1})}
  \MOOJointRow{\{E\mathbin{\Vert} C_{4z}^{+}\}}{(0,n_{x},n_{z})}{0}{0}{(0,0,0)}{(0,M_{2},M_{1})}
  \MOOJointRow{\{E\mathbin{\Vert} C_{4x}^{-}\}}{(n_{x},n_{z},0)}{0}{0}{(0,0,0)}{(M_{2},M_{1},0)}
  \MOOJointRow{\{E\mathbin{\Vert} C_{2d}\}}{(-n_{x},n_{z},0)}{0}{0}{(0,0,0)}{(-M_{2},M_{1},0)}
  \MOOJointRow{\{E\mathbin{\Vert} C_{2f}\}}{(-n_{x},-n_{z},0)}{0}{0}{(0,0,0)}{(-M_{2},-M_{1},0)}
  \MOOJointRow{\{E\mathbin{\Vert} C_{4x}^{+}\}}{(n_{x},-n_{z},0)}{0}{0}{(0,0,0)}{(M_{2},-M_{1},0)}
  \MOOJointRow{\{E\mathbin{\Vert} C_{4y}^{+}\}}{(n_{z},0,-n_{x})}{0}{0}{(0,0,0)}{(M_{1},0,-M_{2})}
  \MOOJointRow{\{E\mathbin{\Vert} C_{2c}\}}{(n_{z},0,n_{x})}{0}{0}{(0,0,0)}{(M_{1},0,M_{2})}
  \MOOJointRow{\{E\mathbin{\Vert} C_{4y}^{-}\}}{(-n_{z},0,n_{x})}{0}{0}{(0,0,0)}{(-M_{1},0,M_{2})}
  \MOOJointRow{\{E\mathbin{\Vert} C_{2e}\}}{(-n_{z},0,-n_{x})}{0}{0}{(0,0,0)}{(-M_{1},0,-M_{2})}
}
\MOOJointClass{24}{e}{\(G_{e}=\bigl\{\)\(\{E\mathbin{\Vert} E\}\),\allowbreak{} \(\{E\mathbin{\Vert} I\}\),\allowbreak{} \(\{C_{2\perp}\Theta\mathbin{\Vert} C_{2c}\}\),\allowbreak{} \(\{C_{2\perp}\Theta\mathbin{\Vert} \sigma_{dc}\}\)\(\bigr\}\)}{
  \MOOJointRow{\{E\mathbin{\Vert} E\}}{(n_{x},n_{y},-n_{x})}{0}{0}{(0,0,0)}{(-M_{1},M_{2},M_{1})}
  \MOOJointRow{\{E\mathbin{\Vert} C_{2z}\}}{(-n_{x},-n_{y},-n_{x})}{0}{0}{(0,0,0)}{(M_{1},-M_{2},M_{1})}
  \MOOJointRow{\{E\mathbin{\Vert} C_{2y}\}}{(-n_{x},n_{y},n_{x})}{0}{0}{(0,0,0)}{(M_{1},M_{2},-M_{1})}
  \MOOJointRow{\{E\mathbin{\Vert} C_{2x}\}}{(n_{x},-n_{y},n_{x})}{0}{0}{(0,0,0)}{(-M_{1},-M_{2},-M_{1})}
  \MOOJointRow{\{E\mathbin{\Vert} C_{31}^{+}\}}{(-n_{x},n_{x},n_{y})}{0}{0}{(0,0,0)}{(M_{1},-M_{1},M_{2})}
  \MOOJointRow{\{E\mathbin{\Vert} C_{34}^{+}\}}{(-n_{x},-n_{x},-n_{y})}{0}{0}{(0,0,0)}{(M_{1},M_{1},-M_{2})}
  \MOOJointRow{\{E\mathbin{\Vert} C_{33}^{+}\}}{(n_{x},-n_{x},n_{y})}{0}{0}{(0,0,0)}{(-M_{1},M_{1},M_{2})}
  \MOOJointRow{\{E\mathbin{\Vert} C_{32}^{+}\}}{(n_{x},n_{x},-n_{y})}{0}{0}{(0,0,0)}{(-M_{1},-M_{1},-M_{2})}
  \MOOJointRow{\{E\mathbin{\Vert} C_{31}^{-}\}}{(n_{y},-n_{x},n_{x})}{0}{0}{(0,0,0)}{(M_{2},M_{1},-M_{1})}
  \MOOJointRow{\{E\mathbin{\Vert} C_{33}^{-}\}}{(-n_{y},-n_{x},-n_{x})}{0}{0}{(0,0,0)}{(-M_{2},M_{1},M_{1})}
  \MOOJointRow{\{E\mathbin{\Vert} C_{32}^{-}\}}{(n_{y},n_{x},-n_{x})}{0}{0}{(0,0,0)}{(M_{2},-M_{1},M_{1})}
  \MOOJointRow{\{E\mathbin{\Vert} C_{34}^{-}\}}{(-n_{y},n_{x},n_{x})}{0}{0}{(0,0,0)}{(-M_{2},-M_{1},-M_{1})}
  \MOOJointRow{\{E\mathbin{\Vert} C_{2a}\}}{(n_{y},n_{x},n_{x})}{0}{0}{(0,0,0)}{(M_{2},-M_{1},-M_{1})}
  \MOOJointRow{\{E\mathbin{\Vert} C_{2b}\}}{(-n_{y},-n_{x},n_{x})}{0}{0}{(0,0,0)}{(-M_{2},M_{1},-M_{1})}
  \MOOJointRow{\{E\mathbin{\Vert} C_{4z}^{-}\}}{(n_{y},-n_{x},-n_{x})}{0}{0}{(0,0,0)}{(M_{2},M_{1},M_{1})}
  \MOOJointRow{\{E\mathbin{\Vert} C_{4z}^{+}\}}{(-n_{y},n_{x},-n_{x})}{0}{0}{(0,0,0)}{(-M_{2},-M_{1},M_{1})}
  \MOOJointRow{\{E\mathbin{\Vert} C_{4x}^{-}\}}{(n_{x},-n_{x},-n_{y})}{0}{0}{(0,0,0)}{(-M_{1},M_{1},-M_{2})}
  \MOOJointRow{\{E\mathbin{\Vert} C_{2d}\}}{(-n_{x},-n_{x},n_{y})}{0}{0}{(0,0,0)}{(M_{1},M_{1},M_{2})}
  \MOOJointRow{\{E\mathbin{\Vert} C_{2f}\}}{(-n_{x},n_{x},-n_{y})}{0}{0}{(0,0,0)}{(M_{1},-M_{1},-M_{2})}
  \MOOJointRow{\{E\mathbin{\Vert} C_{4x}^{+}\}}{(n_{x},n_{x},n_{y})}{0}{0}{(0,0,0)}{(-M_{1},-M_{1},M_{2})}
  \MOOJointRow{\{E\mathbin{\Vert} C_{4y}^{+}\}}{(-n_{x},n_{y},-n_{x})}{0}{0}{(0,0,0)}{(M_{1},M_{2},M_{1})}
  \MOOJointRow{\{E\mathbin{\Vert} C_{2c}\}}{(-n_{x},-n_{y},n_{x})}{0}{0}{(0,0,0)}{(M_{1},-M_{2},-M_{1})}
  \MOOJointRow{\{E\mathbin{\Vert} C_{4y}^{-}\}}{(n_{x},n_{y},n_{x})}{0}{0}{(0,0,0)}{(-M_{1},M_{2},-M_{1})}
  \MOOJointRow{\{E\mathbin{\Vert} C_{2e}\}}{(n_{x},-n_{y},-n_{x})}{0}{0}{(0,0,0)}{(-M_{1},-M_{2},M_{1})}
}
\MOOJointClass{48}{f}{\(G_{f}=\bigl\{\)\(\{E\mathbin{\Vert} E\}\),\allowbreak{} \(\{E\mathbin{\Vert} I\}\)\(\bigr\}\)}{
  \MOOJointRow{\{E\mathbin{\Vert} E\}}{(n_{x},n_{y},n_{z})}{0}{0}{(0,0,0)}{(M_{3},M_{2},M_{1})}
  \MOOJointRow{\{E\mathbin{\Vert} C_{2z}\}}{(-n_{x},-n_{y},n_{z})}{0}{0}{(0,0,0)}{(-M_{3},-M_{2},M_{1})}
  \MOOJointRow{\{E\mathbin{\Vert} C_{2y}\}}{(-n_{x},n_{y},-n_{z})}{0}{0}{(0,0,0)}{(-M_{3},M_{2},-M_{1})}
  \MOOJointRow{\{E\mathbin{\Vert} C_{2x}\}}{(n_{x},-n_{y},-n_{z})}{0}{0}{(0,0,0)}{(M_{3},-M_{2},-M_{1})}
  \MOOJointRow{\{E\mathbin{\Vert} C_{31}^{+}\}}{(n_{z},n_{x},n_{y})}{0}{0}{(0,0,0)}{(M_{1},M_{3},M_{2})}
  \MOOJointRow{\{E\mathbin{\Vert} C_{34}^{+}\}}{(n_{z},-n_{x},-n_{y})}{0}{0}{(0,0,0)}{(M_{1},-M_{3},-M_{2})}
  \MOOJointRow{\{E\mathbin{\Vert} C_{33}^{+}\}}{(-n_{z},-n_{x},n_{y})}{0}{0}{(0,0,0)}{(-M_{1},-M_{3},M_{2})}
  \MOOJointRow{\{E\mathbin{\Vert} C_{32}^{+}\}}{(-n_{z},n_{x},-n_{y})}{0}{0}{(0,0,0)}{(-M_{1},M_{3},-M_{2})}
  \MOOJointRow{\{E\mathbin{\Vert} C_{31}^{-}\}}{(n_{y},n_{z},n_{x})}{0}{0}{(0,0,0)}{(M_{2},M_{1},M_{3})}
  \MOOJointRow{\{E\mathbin{\Vert} C_{33}^{-}\}}{(-n_{y},n_{z},-n_{x})}{0}{0}{(0,0,0)}{(-M_{2},M_{1},-M_{3})}
  \MOOJointRow{\{E\mathbin{\Vert} C_{32}^{-}\}}{(n_{y},-n_{z},-n_{x})}{0}{0}{(0,0,0)}{(M_{2},-M_{1},-M_{3})}
  \MOOJointRow{\{E\mathbin{\Vert} C_{34}^{-}\}}{(-n_{y},-n_{z},n_{x})}{0}{0}{(0,0,0)}{(-M_{2},-M_{1},M_{3})}
  \MOOJointRow{\{E\mathbin{\Vert} C_{2a}\}}{(n_{y},n_{x},-n_{z})}{0}{0}{(0,0,0)}{(M_{2},M_{3},-M_{1})}
  \MOOJointRow{\{E\mathbin{\Vert} C_{2b}\}}{(-n_{y},-n_{x},-n_{z})}{0}{0}{(0,0,0)}{(-M_{2},-M_{3},-M_{1})}
  \MOOJointRow{\{E\mathbin{\Vert} C_{4z}^{-}\}}{(n_{y},-n_{x},n_{z})}{0}{0}{(0,0,0)}{(M_{2},-M_{3},M_{1})}
  \MOOJointRow{\{E\mathbin{\Vert} C_{4z}^{+}\}}{(-n_{y},n_{x},n_{z})}{0}{0}{(0,0,0)}{(-M_{2},M_{3},M_{1})}
  \MOOJointRow{\{E\mathbin{\Vert} C_{4x}^{-}\}}{(n_{x},n_{z},-n_{y})}{0}{0}{(0,0,0)}{(M_{3},M_{1},-M_{2})}
  \MOOJointRow{\{E\mathbin{\Vert} C_{2d}\}}{(-n_{x},n_{z},n_{y})}{0}{0}{(0,0,0)}{(-M_{3},M_{1},M_{2})}
  \MOOJointRow{\{E\mathbin{\Vert} C_{2f}\}}{(-n_{x},-n_{z},-n_{y})}{0}{0}{(0,0,0)}{(-M_{3},-M_{1},-M_{2})}
  \MOOJointRow{\{E\mathbin{\Vert} C_{4x}^{+}\}}{(n_{x},-n_{z},n_{y})}{0}{0}{(0,0,0)}{(M_{3},-M_{1},M_{2})}
  \MOOJointRow{\{E\mathbin{\Vert} C_{4y}^{+}\}}{(n_{z},n_{y},-n_{x})}{0}{0}{(0,0,0)}{(M_{1},M_{2},-M_{3})}
  \MOOJointRow{\{E\mathbin{\Vert} C_{2c}\}}{(n_{z},-n_{y},n_{x})}{0}{0}{(0,0,0)}{(M_{1},-M_{2},M_{3})}
  \MOOJointRow{\{E\mathbin{\Vert} C_{4y}^{-}\}}{(-n_{z},n_{y},n_{x})}{0}{0}{(0,0,0)}{(-M_{1},M_{2},M_{3})}
  \MOOJointRow{\{E\mathbin{\Vert} C_{2e}\}}{(-n_{z},-n_{y},-n_{x})}{0}{0}{(0,0,0)}{(-M_{1},-M_{2},-M_{3})}
  \MOOJointRow{\{C_{2\perp}\Theta\mathbin{\Vert} E\}}{(-n_{x},-n_{y},-n_{z})}{0}{0}{(0,0,0)}{(-M_{3},-M_{2},-M_{1})}
  \MOOJointRow{\{C_{2\perp}\Theta\mathbin{\Vert} C_{2z}\}}{(n_{x},n_{y},-n_{z})}{0}{0}{(0,0,0)}{(M_{3},M_{2},-M_{1})}
  \MOOJointRow{\{C_{2\perp}\Theta\mathbin{\Vert} C_{2y}\}}{(n_{x},-n_{y},n_{z})}{0}{0}{(0,0,0)}{(M_{3},-M_{2},M_{1})}
  \MOOJointRow{\{C_{2\perp}\Theta\mathbin{\Vert} C_{2x}\}}{(-n_{x},n_{y},n_{z})}{0}{0}{(0,0,0)}{(-M_{3},M_{2},M_{1})}
  \MOOJointRow{\{C_{2\perp}\Theta\mathbin{\Vert} C_{31}^{+}\}}{(-n_{z},-n_{x},-n_{y})}{0}{0}{(0,0,0)}{(-M_{1},-M_{3},-M_{2})}
  \MOOJointRow{\{C_{2\perp}\Theta\mathbin{\Vert} C_{34}^{+}\}}{(-n_{z},n_{x},n_{y})}{0}{0}{(0,0,0)}{(-M_{1},M_{3},M_{2})}
  \MOOJointRow{\{C_{2\perp}\Theta\mathbin{\Vert} C_{33}^{+}\}}{(n_{z},n_{x},-n_{y})}{0}{0}{(0,0,0)}{(M_{1},M_{3},-M_{2})}
  \MOOJointRow{\{C_{2\perp}\Theta\mathbin{\Vert} C_{32}^{+}\}}{(n_{z},-n_{x},n_{y})}{0}{0}{(0,0,0)}{(M_{1},-M_{3},M_{2})}
  \MOOJointRow{\{C_{2\perp}\Theta\mathbin{\Vert} C_{31}^{-}\}}{(-n_{y},-n_{z},-n_{x})}{0}{0}{(0,0,0)}{(-M_{2},-M_{1},-M_{3})}
  \MOOJointRow{\{C_{2\perp}\Theta\mathbin{\Vert} C_{33}^{-}\}}{(n_{y},-n_{z},n_{x})}{0}{0}{(0,0,0)}{(M_{2},-M_{1},M_{3})}
  \MOOJointRow{\{C_{2\perp}\Theta\mathbin{\Vert} C_{32}^{-}\}}{(-n_{y},n_{z},n_{x})}{0}{0}{(0,0,0)}{(-M_{2},M_{1},M_{3})}
  \MOOJointRow{\{C_{2\perp}\Theta\mathbin{\Vert} C_{34}^{-}\}}{(n_{y},n_{z},-n_{x})}{0}{0}{(0,0,0)}{(M_{2},M_{1},-M_{3})}
  \MOOJointRow{\{C_{2\perp}\Theta\mathbin{\Vert} C_{2a}\}}{(-n_{y},-n_{x},n_{z})}{0}{0}{(0,0,0)}{(-M_{2},-M_{3},M_{1})}
  \MOOJointRow{\{C_{2\perp}\Theta\mathbin{\Vert} C_{2b}\}}{(n_{y},n_{x},n_{z})}{0}{0}{(0,0,0)}{(M_{2},M_{3},M_{1})}
  \MOOJointRow{\{C_{2\perp}\Theta\mathbin{\Vert} C_{4z}^{-}\}}{(-n_{y},n_{x},-n_{z})}{0}{0}{(0,0,0)}{(-M_{2},M_{3},-M_{1})}
  \MOOJointRow{\{C_{2\perp}\Theta\mathbin{\Vert} C_{4z}^{+}\}}{(n_{y},-n_{x},-n_{z})}{0}{0}{(0,0,0)}{(M_{2},-M_{3},-M_{1})}
  \MOOJointRow{\{C_{2\perp}\Theta\mathbin{\Vert} C_{4x}^{-}\}}{(-n_{x},-n_{z},n_{y})}{0}{0}{(0,0,0)}{(-M_{3},-M_{1},M_{2})}
  \MOOJointRow{\{C_{2\perp}\Theta\mathbin{\Vert} C_{2d}\}}{(n_{x},-n_{z},-n_{y})}{0}{0}{(0,0,0)}{(M_{3},-M_{1},-M_{2})}
  \MOOJointRow{\{C_{2\perp}\Theta\mathbin{\Vert} C_{2f}\}}{(n_{x},n_{z},n_{y})}{0}{0}{(0,0,0)}{(M_{3},M_{1},M_{2})}
  \MOOJointRow{\{C_{2\perp}\Theta\mathbin{\Vert} C_{4x}^{+}\}}{(-n_{x},n_{z},-n_{y})}{0}{0}{(0,0,0)}{(-M_{3},M_{1},-M_{2})}
  \MOOJointRow{\{C_{2\perp}\Theta\mathbin{\Vert} C_{4y}^{+}\}}{(-n_{z},-n_{y},n_{x})}{0}{0}{(0,0,0)}{(-M_{1},-M_{2},M_{3})}
  \MOOJointRow{\{C_{2\perp}\Theta\mathbin{\Vert} C_{2c}\}}{(-n_{z},n_{y},-n_{x})}{0}{0}{(0,0,0)}{(-M_{1},M_{2},-M_{3})}
  \MOOJointRow{\{C_{2\perp}\Theta\mathbin{\Vert} C_{4y}^{-}\}}{(n_{z},-n_{y},-n_{x})}{0}{0}{(0,0,0)}{(M_{1},-M_{2},-M_{3})}
  \MOOJointRow{\{C_{2\perp}\Theta\mathbin{\Vert} C_{2e}\}}{(n_{z},n_{y},n_{x})}{0}{0}{(0,0,0)}{(M_{1},M_{2},M_{3})}
}
\MOOJointEndTable

\MOOJointTable{Wyckoff MOOs and tensorial forms for \mbox{\texttt{221.1.2.1.L}}, \mbox{\texttt{222.1.2.1.L}}, \mbox{\texttt{223.1.2.1.L}}, \mbox{\texttt{224.1.2.1.L}}, \mbox{\texttt{225.1.2.1.L}}, \mbox{\texttt{226.1.2.1.L}}, \mbox{\texttt{227.1.2.1.L}}, \mbox{\texttt{228.1.2.1.L}}, \mbox{\texttt{229.1.2.1.L}}, \mbox{\texttt{230.1.2.1.L}}}{tab:magnetic-orientation-171,tab:moo-responses-171}
\MOOJointClass{6}{a}{\(G_{a}=\bigl\{\)\(\{E\mathbin{\Vert} E\}\),\allowbreak{} \(\{E\mathbin{\Vert} C_{2y}\}\),\allowbreak{} \(\{E\mathbin{\Vert} S_{4y}^{+}\}\),\allowbreak{} \(\{E\mathbin{\Vert} S_{4y}^{-}\}\),\allowbreak{} \(\{\Theta\mathbin{\Vert} C_{4y}^{+}\}\),\allowbreak{} \(\{\Theta\mathbin{\Vert} C_{4y}^{-}\}\),\allowbreak{} \(\{\Theta\mathbin{\Vert} I\}\),\allowbreak{} \(\{\Theta\mathbin{\Vert} \sigma_{y}\}\),\allowbreak{} \(\{C_{2\perp}\Theta\mathbin{\Vert} C_{2z}\}\),\allowbreak{} \(\{C_{2\perp}\Theta\mathbin{\Vert} C_{2x}\}\),\allowbreak{} \(\{C_{2\perp}\Theta\mathbin{\Vert} \sigma_{de}\}\),\allowbreak{} \(\{C_{2\perp}\Theta\mathbin{\Vert} \sigma_{dc}\}\),\allowbreak{} \(\{C_{2\perp}\mathbin{\Vert} C_{2c}\}\),\allowbreak{} \(\{C_{2\perp}\mathbin{\Vert} C_{2e}\}\),\allowbreak{} \(\{C_{2\perp}\mathbin{\Vert} \sigma_{z}\}\),\allowbreak{} \(\{C_{2\perp}\mathbin{\Vert} \sigma_{x}\}\)\(\bigr\}\)}{
  \MOOJointRow{\{E\mathbin{\Vert} E\}}{(0,1,0)}{0}{0}{(0,0,0)}{(0,0,0)}
  \MOOJointRow{\{E\mathbin{\Vert} C_{2z}\}}{(0,-1,0)}{0}{0}{(0,0,0)}{(0,0,0)}
  \MOOJointRow{\{E\mathbin{\Vert} C_{31}^{+}\}}{(0,0,1)}{0}{0}{(0,0,0)}{(0,0,0)}
  \MOOJointRow{\{E\mathbin{\Vert} C_{34}^{+}\}}{(0,0,-1)}{0}{0}{(0,0,0)}{(0,0,0)}
  \MOOJointRow{\{E\mathbin{\Vert} C_{31}^{-}\}}{(1,0,0)}{0}{0}{(0,0,0)}{(0,0,0)}
  \MOOJointRow{\{E\mathbin{\Vert} C_{33}^{-}\}}{(-1,0,0)}{0}{0}{(0,0,0)}{(0,0,0)}
}
\MOOJointClass{8}{b}{\(G_{b}=\bigl\{\)\(\{E\mathbin{\Vert} E\}\),\allowbreak{} \(\{E\mathbin{\Vert} C_{31}^{+}\}\),\allowbreak{} \(\{E\mathbin{\Vert} C_{31}^{-}\}\),\allowbreak{} \(\{\Theta\mathbin{\Vert} I\}\),\allowbreak{} \(\{\Theta\mathbin{\Vert} S_{61}^{-}\}\),\allowbreak{} \(\{\Theta\mathbin{\Vert} S_{61}^{+}\}\),\allowbreak{} \(\{C_{2\perp}\Theta\mathbin{\Vert} \sigma_{db}\}\),\allowbreak{} \(\{C_{2\perp}\Theta\mathbin{\Vert} \sigma_{df}\}\),\allowbreak{} \(\{C_{2\perp}\Theta\mathbin{\Vert} \sigma_{de}\}\),\allowbreak{} \(\{C_{2\perp}\mathbin{\Vert} C_{2b}\}\),\allowbreak{} \(\{C_{2\perp}\mathbin{\Vert} C_{2f}\}\),\allowbreak{} \(\{C_{2\perp}\mathbin{\Vert} C_{2e}\}\)\(\bigr\}\)}{
  \MOOJointRow{\{E\mathbin{\Vert} E\}}{(1,1,1)}{0}{B}{(0,0,0)}{(0,0,0)}
  \MOOJointRow{\{E\mathbin{\Vert} C_{2z}\}}{(-1,-1,1)}{0}{B}{(0,0,0)}{(0,0,0)}
  \MOOJointRow{\{E\mathbin{\Vert} C_{2y}\}}{(-1,1,-1)}{0}{B}{(0,0,0)}{(0,0,0)}
  \MOOJointRow{\{E\mathbin{\Vert} C_{2x}\}}{(1,-1,-1)}{0}{B}{(0,0,0)}{(0,0,0)}
  \MOOJointRow{\{E\mathbin{\Vert} \sigma_{db}\}}{(-1,-1,-1)}{0}{-B}{(0,0,0)}{(0,0,0)}
  \MOOJointRow{\{E\mathbin{\Vert} \sigma_{da}\}}{(1,1,-1)}{0}{-B}{(0,0,0)}{(0,0,0)}
  \MOOJointRow{\{E\mathbin{\Vert} S_{4z}^{-}\}}{(-1,1,1)}{0}{-B}{(0,0,0)}{(0,0,0)}
  \MOOJointRow{\{E\mathbin{\Vert} S_{4z}^{+}\}}{(1,-1,1)}{0}{-B}{(0,0,0)}{(0,0,0)}
}
\MOOJointClass{12}{c}{\(G_{c}=\bigl\{\)\(\{E\mathbin{\Vert} E\}\),\allowbreak{} \(\{E\mathbin{\Vert} \sigma_{dc}\}\),\allowbreak{} \(\{\Theta\mathbin{\Vert} C_{2c}\}\),\allowbreak{} \(\{\Theta\mathbin{\Vert} I\}\),\allowbreak{} \(\{C_{2\perp}\Theta\mathbin{\Vert} C_{2y}\}\),\allowbreak{} \(\{C_{2\perp}\Theta\mathbin{\Vert} \sigma_{de}\}\),\allowbreak{} \(\{C_{2\perp}\mathbin{\Vert} C_{2e}\}\),\allowbreak{} \(\{C_{2\perp}\mathbin{\Vert} \sigma_{y}\}\)\(\bigr\}\)}{
  \MOOJointRow{\{E\mathbin{\Vert} E\}}{(1,0,1)}{0}{0}{(0,0,0)}{(0,0,0)}
  \MOOJointRow{\{E\mathbin{\Vert} C_{2z}\}}{(-1,0,1)}{0}{0}{(0,0,0)}{(0,0,0)}
  \MOOJointRow{\{E\mathbin{\Vert} C_{2y}\}}{(-1,0,-1)}{0}{0}{(0,0,0)}{(0,0,0)}
  \MOOJointRow{\{E\mathbin{\Vert} C_{2x}\}}{(1,0,-1)}{0}{0}{(0,0,0)}{(0,0,0)}
  \MOOJointRow{\{E\mathbin{\Vert} C_{31}^{+}\}}{(1,1,0)}{0}{0}{(0,0,0)}{(0,0,0)}
  \MOOJointRow{\{E\mathbin{\Vert} C_{34}^{+}\}}{(1,-1,0)}{0}{0}{(0,0,0)}{(0,0,0)}
  \MOOJointRow{\{E\mathbin{\Vert} C_{33}^{+}\}}{(-1,-1,0)}{0}{0}{(0,0,0)}{(0,0,0)}
  \MOOJointRow{\{E\mathbin{\Vert} C_{32}^{+}\}}{(-1,1,0)}{0}{0}{(0,0,0)}{(0,0,0)}
  \MOOJointRow{\{E\mathbin{\Vert} C_{31}^{-}\}}{(0,1,1)}{0}{0}{(0,0,0)}{(0,0,0)}
  \MOOJointRow{\{E\mathbin{\Vert} C_{33}^{-}\}}{(0,1,-1)}{0}{0}{(0,0,0)}{(0,0,0)}
  \MOOJointRow{\{E\mathbin{\Vert} C_{32}^{-}\}}{(0,-1,-1)}{0}{0}{(0,0,0)}{(0,0,0)}
  \MOOJointRow{\{E\mathbin{\Vert} C_{34}^{-}\}}{(0,-1,1)}{0}{0}{(0,0,0)}{(0,0,0)}
}
\MOOJointClass{24}{d}{\(G_{d}=\bigl\{\)\(\{E\mathbin{\Vert} E\}\),\allowbreak{} \(\{\Theta\mathbin{\Vert} I\}\),\allowbreak{} \(\{C_{2\perp}\Theta\mathbin{\Vert} C_{2y}\}\),\allowbreak{} \(\{C_{2\perp}\mathbin{\Vert} \sigma_{y}\}\)\(\bigr\}\)}{
  \MOOJointRow{\{E\mathbin{\Vert} E\}}{(n_{x},0,n_{z})}{0}{0}{(0,0,0)}{(0,0,0)}
  \MOOJointRow{\{E\mathbin{\Vert} C_{2z}\}}{(-n_{x},0,n_{z})}{0}{0}{(0,0,0)}{(0,0,0)}
  \MOOJointRow{\{E\mathbin{\Vert} C_{2y}\}}{(-n_{x},0,-n_{z})}{0}{0}{(0,0,0)}{(0,0,0)}
  \MOOJointRow{\{E\mathbin{\Vert} C_{2x}\}}{(n_{x},0,-n_{z})}{0}{0}{(0,0,0)}{(0,0,0)}
  \MOOJointRow{\{E\mathbin{\Vert} C_{31}^{+}\}}{(n_{z},n_{x},0)}{0}{0}{(0,0,0)}{(0,0,0)}
  \MOOJointRow{\{E\mathbin{\Vert} C_{34}^{+}\}}{(n_{z},-n_{x},0)}{0}{0}{(0,0,0)}{(0,0,0)}
  \MOOJointRow{\{E\mathbin{\Vert} C_{33}^{+}\}}{(-n_{z},-n_{x},0)}{0}{0}{(0,0,0)}{(0,0,0)}
  \MOOJointRow{\{E\mathbin{\Vert} C_{32}^{+}\}}{(-n_{z},n_{x},0)}{0}{0}{(0,0,0)}{(0,0,0)}
  \MOOJointRow{\{E\mathbin{\Vert} C_{31}^{-}\}}{(0,n_{z},n_{x})}{0}{0}{(0,0,0)}{(0,0,0)}
  \MOOJointRow{\{E\mathbin{\Vert} C_{33}^{-}\}}{(0,n_{z},-n_{x})}{0}{0}{(0,0,0)}{(0,0,0)}
  \MOOJointRow{\{E\mathbin{\Vert} C_{32}^{-}\}}{(0,-n_{z},-n_{x})}{0}{0}{(0,0,0)}{(0,0,0)}
  \MOOJointRow{\{E\mathbin{\Vert} C_{34}^{-}\}}{(0,-n_{z},n_{x})}{0}{0}{(0,0,0)}{(0,0,0)}
  \MOOJointRow{\{E\mathbin{\Vert} \sigma_{db}\}}{(0,-n_{x},-n_{z})}{0}{0}{(0,0,0)}{(0,0,0)}
  \MOOJointRow{\{E\mathbin{\Vert} \sigma_{da}\}}{(0,n_{x},-n_{z})}{0}{0}{(0,0,0)}{(0,0,0)}
  \MOOJointRow{\{E\mathbin{\Vert} S_{4z}^{-}\}}{(0,n_{x},n_{z})}{0}{0}{(0,0,0)}{(0,0,0)}
  \MOOJointRow{\{E\mathbin{\Vert} S_{4z}^{+}\}}{(0,-n_{x},n_{z})}{0}{0}{(0,0,0)}{(0,0,0)}
  \MOOJointRow{\{E\mathbin{\Vert} \sigma_{df}\}}{(-n_{x},-n_{z},0)}{0}{0}{(0,0,0)}{(0,0,0)}
  \MOOJointRow{\{E\mathbin{\Vert} S_{4x}^{-}\}}{(n_{x},-n_{z},0)}{0}{0}{(0,0,0)}{(0,0,0)}
  \MOOJointRow{\{E\mathbin{\Vert} S_{4x}^{+}\}}{(n_{x},n_{z},0)}{0}{0}{(0,0,0)}{(0,0,0)}
  \MOOJointRow{\{E\mathbin{\Vert} \sigma_{dd}\}}{(-n_{x},n_{z},0)}{0}{0}{(0,0,0)}{(0,0,0)}
  \MOOJointRow{\{E\mathbin{\Vert} \sigma_{de}\}}{(-n_{z},0,-n_{x})}{0}{0}{(0,0,0)}{(0,0,0)}
  \MOOJointRow{\{E\mathbin{\Vert} S_{4y}^{+}\}}{(-n_{z},0,n_{x})}{0}{0}{(0,0,0)}{(0,0,0)}
  \MOOJointRow{\{E\mathbin{\Vert} \sigma_{dc}\}}{(n_{z},0,n_{x})}{0}{0}{(0,0,0)}{(0,0,0)}
  \MOOJointRow{\{E\mathbin{\Vert} S_{4y}^{-}\}}{(n_{z},0,-n_{x})}{0}{0}{(0,0,0)}{(0,0,0)}
}
\MOOJointClass{24}{e}{\(G_{e}=\bigl\{\)\(\{E\mathbin{\Vert} E\}\),\allowbreak{} \(\{\Theta\mathbin{\Vert} I\}\),\allowbreak{} \(\{C_{2\perp}\Theta\mathbin{\Vert} \sigma_{dc}\}\),\allowbreak{} \(\{C_{2\perp}\mathbin{\Vert} C_{2c}\}\)\(\bigr\}\)}{
  \MOOJointRow{\{E\mathbin{\Vert} E\}}{(n_{x},n_{y},-n_{x})}{0}{B}{(0,0,0)}{(0,0,0)}
  \MOOJointRow{\{E\mathbin{\Vert} C_{2z}\}}{(-n_{x},-n_{y},-n_{x})}{0}{B}{(0,0,0)}{(0,0,0)}
  \MOOJointRow{\{E\mathbin{\Vert} C_{2y}\}}{(-n_{x},n_{y},n_{x})}{0}{B}{(0,0,0)}{(0,0,0)}
  \MOOJointRow{\{E\mathbin{\Vert} C_{2x}\}}{(n_{x},-n_{y},n_{x})}{0}{B}{(0,0,0)}{(0,0,0)}
  \MOOJointRow{\{E\mathbin{\Vert} C_{31}^{+}\}}{(-n_{x},n_{x},n_{y})}{0}{B}{(0,0,0)}{(0,0,0)}
  \MOOJointRow{\{E\mathbin{\Vert} C_{34}^{+}\}}{(-n_{x},-n_{x},-n_{y})}{0}{B}{(0,0,0)}{(0,0,0)}
  \MOOJointRow{\{E\mathbin{\Vert} C_{33}^{+}\}}{(n_{x},-n_{x},n_{y})}{0}{B}{(0,0,0)}{(0,0,0)}
  \MOOJointRow{\{E\mathbin{\Vert} C_{32}^{+}\}}{(n_{x},n_{x},-n_{y})}{0}{B}{(0,0,0)}{(0,0,0)}
  \MOOJointRow{\{E\mathbin{\Vert} C_{31}^{-}\}}{(n_{y},-n_{x},n_{x})}{0}{B}{(0,0,0)}{(0,0,0)}
  \MOOJointRow{\{E\mathbin{\Vert} C_{33}^{-}\}}{(-n_{y},-n_{x},-n_{x})}{0}{B}{(0,0,0)}{(0,0,0)}
  \MOOJointRow{\{E\mathbin{\Vert} C_{32}^{-}\}}{(n_{y},n_{x},-n_{x})}{0}{B}{(0,0,0)}{(0,0,0)}
  \MOOJointRow{\{E\mathbin{\Vert} C_{34}^{-}\}}{(-n_{y},n_{x},n_{x})}{0}{B}{(0,0,0)}{(0,0,0)}
  \MOOJointRow{\{E\mathbin{\Vert} \sigma_{db}\}}{(-n_{y},-n_{x},n_{x})}{0}{-B}{(0,0,0)}{(0,0,0)}
  \MOOJointRow{\{E\mathbin{\Vert} \sigma_{da}\}}{(n_{y},n_{x},n_{x})}{0}{-B}{(0,0,0)}{(0,0,0)}
  \MOOJointRow{\{E\mathbin{\Vert} S_{4z}^{-}\}}{(-n_{y},n_{x},-n_{x})}{0}{-B}{(0,0,0)}{(0,0,0)}
  \MOOJointRow{\{E\mathbin{\Vert} S_{4z}^{+}\}}{(n_{y},-n_{x},-n_{x})}{0}{-B}{(0,0,0)}{(0,0,0)}
  \MOOJointRow{\{E\mathbin{\Vert} \sigma_{df}\}}{(-n_{x},n_{x},-n_{y})}{0}{-B}{(0,0,0)}{(0,0,0)}
  \MOOJointRow{\{E\mathbin{\Vert} S_{4x}^{-}\}}{(n_{x},n_{x},n_{y})}{0}{-B}{(0,0,0)}{(0,0,0)}
  \MOOJointRow{\{E\mathbin{\Vert} S_{4x}^{+}\}}{(n_{x},-n_{x},-n_{y})}{0}{-B}{(0,0,0)}{(0,0,0)}
  \MOOJointRow{\{E\mathbin{\Vert} \sigma_{dd}\}}{(-n_{x},-n_{x},n_{y})}{0}{-B}{(0,0,0)}{(0,0,0)}
  \MOOJointRow{\{E\mathbin{\Vert} \sigma_{de}\}}{(n_{x},-n_{y},-n_{x})}{0}{-B}{(0,0,0)}{(0,0,0)}
  \MOOJointRow{\{E\mathbin{\Vert} S_{4y}^{+}\}}{(n_{x},n_{y},n_{x})}{0}{-B}{(0,0,0)}{(0,0,0)}
  \MOOJointRow{\{E\mathbin{\Vert} \sigma_{dc}\}}{(-n_{x},-n_{y},n_{x})}{0}{-B}{(0,0,0)}{(0,0,0)}
  \MOOJointRow{\{E\mathbin{\Vert} S_{4y}^{-}\}}{(-n_{x},n_{y},-n_{x})}{0}{-B}{(0,0,0)}{(0,0,0)}
}
\MOOJointClass{48}{f}{\(G_{f}=\bigl\{\)\(\{E\mathbin{\Vert} E\}\),\allowbreak{} \(\{\Theta\mathbin{\Vert} I\}\)\(\bigr\}\)}{
  \MOOJointRow{\{E\mathbin{\Vert} E\}}{(n_{x},n_{y},n_{z})}{0}{B}{(0,0,0)}{(0,0,0)}
  \MOOJointRow{\{E\mathbin{\Vert} C_{2z}\}}{(-n_{x},-n_{y},n_{z})}{0}{B}{(0,0,0)}{(0,0,0)}
  \MOOJointRow{\{E\mathbin{\Vert} C_{2y}\}}{(-n_{x},n_{y},-n_{z})}{0}{B}{(0,0,0)}{(0,0,0)}
  \MOOJointRow{\{E\mathbin{\Vert} C_{2x}\}}{(n_{x},-n_{y},-n_{z})}{0}{B}{(0,0,0)}{(0,0,0)}
  \MOOJointRow{\{E\mathbin{\Vert} C_{31}^{+}\}}{(n_{z},n_{x},n_{y})}{0}{B}{(0,0,0)}{(0,0,0)}
  \MOOJointRow{\{E\mathbin{\Vert} C_{34}^{+}\}}{(n_{z},-n_{x},-n_{y})}{0}{B}{(0,0,0)}{(0,0,0)}
  \MOOJointRow{\{E\mathbin{\Vert} C_{33}^{+}\}}{(-n_{z},-n_{x},n_{y})}{0}{B}{(0,0,0)}{(0,0,0)}
  \MOOJointRow{\{E\mathbin{\Vert} C_{32}^{+}\}}{(-n_{z},n_{x},-n_{y})}{0}{B}{(0,0,0)}{(0,0,0)}
  \MOOJointRow{\{E\mathbin{\Vert} C_{31}^{-}\}}{(n_{y},n_{z},n_{x})}{0}{B}{(0,0,0)}{(0,0,0)}
  \MOOJointRow{\{E\mathbin{\Vert} C_{33}^{-}\}}{(-n_{y},n_{z},-n_{x})}{0}{B}{(0,0,0)}{(0,0,0)}
  \MOOJointRow{\{E\mathbin{\Vert} C_{32}^{-}\}}{(n_{y},-n_{z},-n_{x})}{0}{B}{(0,0,0)}{(0,0,0)}
  \MOOJointRow{\{E\mathbin{\Vert} C_{34}^{-}\}}{(-n_{y},-n_{z},n_{x})}{0}{B}{(0,0,0)}{(0,0,0)}
  \MOOJointRow{\{E\mathbin{\Vert} \sigma_{db}\}}{(-n_{y},-n_{x},-n_{z})}{0}{-B}{(0,0,0)}{(0,0,0)}
  \MOOJointRow{\{E\mathbin{\Vert} \sigma_{da}\}}{(n_{y},n_{x},-n_{z})}{0}{-B}{(0,0,0)}{(0,0,0)}
  \MOOJointRow{\{E\mathbin{\Vert} S_{4z}^{-}\}}{(-n_{y},n_{x},n_{z})}{0}{-B}{(0,0,0)}{(0,0,0)}
  \MOOJointRow{\{E\mathbin{\Vert} S_{4z}^{+}\}}{(n_{y},-n_{x},n_{z})}{0}{-B}{(0,0,0)}{(0,0,0)}
  \MOOJointRow{\{E\mathbin{\Vert} \sigma_{df}\}}{(-n_{x},-n_{z},-n_{y})}{0}{-B}{(0,0,0)}{(0,0,0)}
  \MOOJointRow{\{E\mathbin{\Vert} S_{4x}^{-}\}}{(n_{x},-n_{z},n_{y})}{0}{-B}{(0,0,0)}{(0,0,0)}
  \MOOJointRow{\{E\mathbin{\Vert} S_{4x}^{+}\}}{(n_{x},n_{z},-n_{y})}{0}{-B}{(0,0,0)}{(0,0,0)}
  \MOOJointRow{\{E\mathbin{\Vert} \sigma_{dd}\}}{(-n_{x},n_{z},n_{y})}{0}{-B}{(0,0,0)}{(0,0,0)}
  \MOOJointRow{\{E\mathbin{\Vert} \sigma_{de}\}}{(-n_{z},-n_{y},-n_{x})}{0}{-B}{(0,0,0)}{(0,0,0)}
  \MOOJointRow{\{E\mathbin{\Vert} S_{4y}^{+}\}}{(-n_{z},n_{y},n_{x})}{0}{-B}{(0,0,0)}{(0,0,0)}
  \MOOJointRow{\{E\mathbin{\Vert} \sigma_{dc}\}}{(n_{z},-n_{y},n_{x})}{0}{-B}{(0,0,0)}{(0,0,0)}
  \MOOJointRow{\{E\mathbin{\Vert} S_{4y}^{-}\}}{(n_{z},n_{y},-n_{x})}{0}{-B}{(0,0,0)}{(0,0,0)}
  \MOOJointRow{\{C_{2\perp}\Theta\mathbin{\Vert} E\}}{(-n_{x},-n_{y},-n_{z})}{0}{-B}{(0,0,0)}{(0,0,0)}
  \MOOJointRow{\{C_{2\perp}\Theta\mathbin{\Vert} C_{2z}\}}{(n_{x},n_{y},-n_{z})}{0}{-B}{(0,0,0)}{(0,0,0)}
  \MOOJointRow{\{C_{2\perp}\Theta\mathbin{\Vert} C_{2y}\}}{(n_{x},-n_{y},n_{z})}{0}{-B}{(0,0,0)}{(0,0,0)}
  \MOOJointRow{\{C_{2\perp}\Theta\mathbin{\Vert} C_{2x}\}}{(-n_{x},n_{y},n_{z})}{0}{-B}{(0,0,0)}{(0,0,0)}
  \MOOJointRow{\{C_{2\perp}\Theta\mathbin{\Vert} C_{31}^{+}\}}{(-n_{z},-n_{x},-n_{y})}{0}{-B}{(0,0,0)}{(0,0,0)}
  \MOOJointRow{\{C_{2\perp}\Theta\mathbin{\Vert} C_{34}^{+}\}}{(-n_{z},n_{x},n_{y})}{0}{-B}{(0,0,0)}{(0,0,0)}
  \MOOJointRow{\{C_{2\perp}\Theta\mathbin{\Vert} C_{33}^{+}\}}{(n_{z},n_{x},-n_{y})}{0}{-B}{(0,0,0)}{(0,0,0)}
  \MOOJointRow{\{C_{2\perp}\Theta\mathbin{\Vert} C_{32}^{+}\}}{(n_{z},-n_{x},n_{y})}{0}{-B}{(0,0,0)}{(0,0,0)}
  \MOOJointRow{\{C_{2\perp}\Theta\mathbin{\Vert} C_{31}^{-}\}}{(-n_{y},-n_{z},-n_{x})}{0}{-B}{(0,0,0)}{(0,0,0)}
  \MOOJointRow{\{C_{2\perp}\Theta\mathbin{\Vert} C_{33}^{-}\}}{(n_{y},-n_{z},n_{x})}{0}{-B}{(0,0,0)}{(0,0,0)}
  \MOOJointRow{\{C_{2\perp}\Theta\mathbin{\Vert} C_{32}^{-}\}}{(-n_{y},n_{z},n_{x})}{0}{-B}{(0,0,0)}{(0,0,0)}
  \MOOJointRow{\{C_{2\perp}\Theta\mathbin{\Vert} C_{34}^{-}\}}{(n_{y},n_{z},-n_{x})}{0}{-B}{(0,0,0)}{(0,0,0)}
  \MOOJointRow{\{C_{2\perp}\Theta\mathbin{\Vert} \sigma_{db}\}}{(n_{y},n_{x},n_{z})}{0}{B}{(0,0,0)}{(0,0,0)}
  \MOOJointRow{\{C_{2\perp}\Theta\mathbin{\Vert} \sigma_{da}\}}{(-n_{y},-n_{x},n_{z})}{0}{B}{(0,0,0)}{(0,0,0)}
  \MOOJointRow{\{C_{2\perp}\Theta\mathbin{\Vert} S_{4z}^{-}\}}{(n_{y},-n_{x},-n_{z})}{0}{B}{(0,0,0)}{(0,0,0)}
  \MOOJointRow{\{C_{2\perp}\Theta\mathbin{\Vert} S_{4z}^{+}\}}{(-n_{y},n_{x},-n_{z})}{0}{B}{(0,0,0)}{(0,0,0)}
  \MOOJointRow{\{C_{2\perp}\Theta\mathbin{\Vert} \sigma_{df}\}}{(n_{x},n_{z},n_{y})}{0}{B}{(0,0,0)}{(0,0,0)}
  \MOOJointRow{\{C_{2\perp}\Theta\mathbin{\Vert} S_{4x}^{-}\}}{(-n_{x},n_{z},-n_{y})}{0}{B}{(0,0,0)}{(0,0,0)}
  \MOOJointRow{\{C_{2\perp}\Theta\mathbin{\Vert} S_{4x}^{+}\}}{(-n_{x},-n_{z},n_{y})}{0}{B}{(0,0,0)}{(0,0,0)}
  \MOOJointRow{\{C_{2\perp}\Theta\mathbin{\Vert} \sigma_{dd}\}}{(n_{x},-n_{z},-n_{y})}{0}{B}{(0,0,0)}{(0,0,0)}
  \MOOJointRow{\{C_{2\perp}\Theta\mathbin{\Vert} \sigma_{de}\}}{(n_{z},n_{y},n_{x})}{0}{B}{(0,0,0)}{(0,0,0)}
  \MOOJointRow{\{C_{2\perp}\Theta\mathbin{\Vert} S_{4y}^{+}\}}{(n_{z},-n_{y},-n_{x})}{0}{B}{(0,0,0)}{(0,0,0)}
  \MOOJointRow{\{C_{2\perp}\Theta\mathbin{\Vert} \sigma_{dc}\}}{(-n_{z},n_{y},-n_{x})}{0}{B}{(0,0,0)}{(0,0,0)}
  \MOOJointRow{\{C_{2\perp}\Theta\mathbin{\Vert} S_{4y}^{-}\}}{(-n_{z},-n_{y},n_{x})}{0}{B}{(0,0,0)}{(0,0,0)}
}
\MOOJointEndTable

\MOOJointTable{Wyckoff MOOs and tensorial forms for \mbox{\texttt{221.1.2.2.L}}, \mbox{\texttt{222.1.2.2.L}}, \mbox{\texttt{223.1.2.2.L}}, \mbox{\texttt{224.1.2.2.L}}, \mbox{\texttt{225.1.2.2.L}}, \mbox{\texttt{226.1.2.2.L}}, \mbox{\texttt{227.1.2.2.L}}, \mbox{\texttt{228.1.2.2.L}}, \mbox{\texttt{229.1.2.2.L}}, \mbox{\texttt{230.1.2.2.L}}}{tab:magnetic-orientation-172,tab:moo-responses-172}
\MOOJointClass{6}{a}{\(G_{a}=\bigl\{\)\(\{E\mathbin{\Vert} E\}\),\allowbreak{} \(\{E\mathbin{\Vert} C_{2y}\}\),\allowbreak{} \(\{E\mathbin{\Vert} C_{4y}^{+}\}\),\allowbreak{} \(\{E\mathbin{\Vert} C_{4y}^{-}\}\),\allowbreak{} \(\{\Theta\mathbin{\Vert} I\}\),\allowbreak{} \(\{\Theta\mathbin{\Vert} \sigma_{y}\}\),\allowbreak{} \(\{\Theta\mathbin{\Vert} S_{4y}^{-}\}\),\allowbreak{} \(\{\Theta\mathbin{\Vert} S_{4y}^{+}\}\),\allowbreak{} \(\{C_{2\perp}\Theta\mathbin{\Vert} C_{2z}\}\),\allowbreak{} \(\{C_{2\perp}\Theta\mathbin{\Vert} C_{2x}\}\),\allowbreak{} \(\{C_{2\perp}\Theta\mathbin{\Vert} C_{2c}\}\),\allowbreak{} \(\{C_{2\perp}\Theta\mathbin{\Vert} C_{2e}\}\),\allowbreak{} \(\{C_{2\perp}\mathbin{\Vert} \sigma_{z}\}\),\allowbreak{} \(\{C_{2\perp}\mathbin{\Vert} \sigma_{x}\}\),\allowbreak{} \(\{C_{2\perp}\mathbin{\Vert} \sigma_{dc}\}\),\allowbreak{} \(\{C_{2\perp}\mathbin{\Vert} \sigma_{de}\}\)\(\bigr\}\)}{
  \MOOJointRow{\{E\mathbin{\Vert} E\}}{(0,1,0)}{0}{0}{(0,0,0)}{(0,0,0)}
  \MOOJointRow{\{E\mathbin{\Vert} C_{2z}\}}{(0,-1,0)}{0}{0}{(0,0,0)}{(0,0,0)}
  \MOOJointRow{\{E\mathbin{\Vert} C_{31}^{+}\}}{(0,0,1)}{0}{0}{(0,0,0)}{(0,0,0)}
  \MOOJointRow{\{E\mathbin{\Vert} C_{34}^{+}\}}{(0,0,-1)}{0}{0}{(0,0,0)}{(0,0,0)}
  \MOOJointRow{\{E\mathbin{\Vert} C_{31}^{-}\}}{(1,0,0)}{0}{0}{(0,0,0)}{(0,0,0)}
  \MOOJointRow{\{E\mathbin{\Vert} C_{33}^{-}\}}{(-1,0,0)}{0}{0}{(0,0,0)}{(0,0,0)}
}
\MOOJointClass{8}{b}{\(G_{b}=\bigl\{\)\(\{E\mathbin{\Vert} E\}\),\allowbreak{} \(\{E\mathbin{\Vert} C_{34}^{+}\}\),\allowbreak{} \(\{E\mathbin{\Vert} C_{34}^{-}\}\),\allowbreak{} \(\{\Theta\mathbin{\Vert} I\}\),\allowbreak{} \(\{\Theta\mathbin{\Vert} S_{64}^{-}\}\),\allowbreak{} \(\{\Theta\mathbin{\Vert} S_{64}^{+}\}\),\allowbreak{} \(\{C_{2\perp}\Theta\mathbin{\Vert} C_{2a}\}\),\allowbreak{} \(\{C_{2\perp}\Theta\mathbin{\Vert} C_{2d}\}\),\allowbreak{} \(\{C_{2\perp}\Theta\mathbin{\Vert} C_{2e}\}\),\allowbreak{} \(\{C_{2\perp}\mathbin{\Vert} \sigma_{da}\}\),\allowbreak{} \(\{C_{2\perp}\mathbin{\Vert} \sigma_{dd}\}\),\allowbreak{} \(\{C_{2\perp}\mathbin{\Vert} \sigma_{de}\}\)\(\bigr\}\)}{
  \MOOJointRow{\{E\mathbin{\Vert} E\}}{(1,-1,1)}{0}{0}{(0,0,0)}{(0,0,0)}
  \MOOJointRow{\{E\mathbin{\Vert} C_{2z}\}}{(-1,1,1)}{0}{0}{(0,0,0)}{(0,0,0)}
  \MOOJointRow{\{E\mathbin{\Vert} C_{2y}\}}{(-1,-1,-1)}{0}{0}{(0,0,0)}{(0,0,0)}
  \MOOJointRow{\{E\mathbin{\Vert} C_{2x}\}}{(1,1,-1)}{0}{0}{(0,0,0)}{(0,0,0)}
  \MOOJointRow{\{E\mathbin{\Vert} C_{2a}\}}{(-1,1,-1)}{0}{0}{(0,0,0)}{(0,0,0)}
  \MOOJointRow{\{E\mathbin{\Vert} C_{2b}\}}{(1,-1,-1)}{0}{0}{(0,0,0)}{(0,0,0)}
  \MOOJointRow{\{E\mathbin{\Vert} C_{4z}^{-}\}}{(-1,-1,1)}{0}{0}{(0,0,0)}{(0,0,0)}
  \MOOJointRow{\{E\mathbin{\Vert} C_{4z}^{+}\}}{(1,1,1)}{0}{0}{(0,0,0)}{(0,0,0)}
}
\MOOJointClass{12}{c}{\(G_{c}=\bigl\{\)\(\{E\mathbin{\Vert} E\}\),\allowbreak{} \(\{E\mathbin{\Vert} C_{2c}\}\),\allowbreak{} \(\{\Theta\mathbin{\Vert} I\}\),\allowbreak{} \(\{\Theta\mathbin{\Vert} \sigma_{dc}\}\),\allowbreak{} \(\{C_{2\perp}\Theta\mathbin{\Vert} C_{2y}\}\),\allowbreak{} \(\{C_{2\perp}\Theta\mathbin{\Vert} C_{2e}\}\),\allowbreak{} \(\{C_{2\perp}\mathbin{\Vert} \sigma_{y}\}\),\allowbreak{} \(\{C_{2\perp}\mathbin{\Vert} \sigma_{de}\}\)\(\bigr\}\)}{
  \MOOJointRow{\{E\mathbin{\Vert} E\}}{(1,0,1)}{0}{0}{(0,0,0)}{(0,0,0)}
  \MOOJointRow{\{E\mathbin{\Vert} C_{2z}\}}{(-1,0,1)}{0}{0}{(0,0,0)}{(0,0,0)}
  \MOOJointRow{\{E\mathbin{\Vert} C_{2y}\}}{(-1,0,-1)}{0}{0}{(0,0,0)}{(0,0,0)}
  \MOOJointRow{\{E\mathbin{\Vert} C_{2x}\}}{(1,0,-1)}{0}{0}{(0,0,0)}{(0,0,0)}
  \MOOJointRow{\{E\mathbin{\Vert} C_{31}^{+}\}}{(1,1,0)}{0}{0}{(0,0,0)}{(0,0,0)}
  \MOOJointRow{\{E\mathbin{\Vert} C_{34}^{+}\}}{(1,-1,0)}{0}{0}{(0,0,0)}{(0,0,0)}
  \MOOJointRow{\{E\mathbin{\Vert} C_{33}^{+}\}}{(-1,-1,0)}{0}{0}{(0,0,0)}{(0,0,0)}
  \MOOJointRow{\{E\mathbin{\Vert} C_{32}^{+}\}}{(-1,1,0)}{0}{0}{(0,0,0)}{(0,0,0)}
  \MOOJointRow{\{E\mathbin{\Vert} C_{31}^{-}\}}{(0,1,1)}{0}{0}{(0,0,0)}{(0,0,0)}
  \MOOJointRow{\{E\mathbin{\Vert} C_{33}^{-}\}}{(0,1,-1)}{0}{0}{(0,0,0)}{(0,0,0)}
  \MOOJointRow{\{E\mathbin{\Vert} C_{32}^{-}\}}{(0,-1,-1)}{0}{0}{(0,0,0)}{(0,0,0)}
  \MOOJointRow{\{E\mathbin{\Vert} C_{34}^{-}\}}{(0,-1,1)}{0}{0}{(0,0,0)}{(0,0,0)}
}
\MOOJointClass{24}{d}{\(G_{d}=\bigl\{\)\(\{E\mathbin{\Vert} E\}\),\allowbreak{} \(\{\Theta\mathbin{\Vert} I\}\),\allowbreak{} \(\{C_{2\perp}\Theta\mathbin{\Vert} C_{2y}\}\),\allowbreak{} \(\{C_{2\perp}\mathbin{\Vert} \sigma_{y}\}\)\(\bigr\}\)}{
  \MOOJointRow{\{E\mathbin{\Vert} E\}}{(n_{x},0,n_{z})}{0}{0}{(0,0,0)}{(0,0,0)}
  \MOOJointRow{\{E\mathbin{\Vert} C_{2z}\}}{(-n_{x},0,n_{z})}{0}{0}{(0,0,0)}{(0,0,0)}
  \MOOJointRow{\{E\mathbin{\Vert} C_{2y}\}}{(-n_{x},0,-n_{z})}{0}{0}{(0,0,0)}{(0,0,0)}
  \MOOJointRow{\{E\mathbin{\Vert} C_{2x}\}}{(n_{x},0,-n_{z})}{0}{0}{(0,0,0)}{(0,0,0)}
  \MOOJointRow{\{E\mathbin{\Vert} C_{31}^{+}\}}{(n_{z},n_{x},0)}{0}{0}{(0,0,0)}{(0,0,0)}
  \MOOJointRow{\{E\mathbin{\Vert} C_{34}^{+}\}}{(n_{z},-n_{x},0)}{0}{0}{(0,0,0)}{(0,0,0)}
  \MOOJointRow{\{E\mathbin{\Vert} C_{33}^{+}\}}{(-n_{z},-n_{x},0)}{0}{0}{(0,0,0)}{(0,0,0)}
  \MOOJointRow{\{E\mathbin{\Vert} C_{32}^{+}\}}{(-n_{z},n_{x},0)}{0}{0}{(0,0,0)}{(0,0,0)}
  \MOOJointRow{\{E\mathbin{\Vert} C_{31}^{-}\}}{(0,n_{z},n_{x})}{0}{0}{(0,0,0)}{(0,0,0)}
  \MOOJointRow{\{E\mathbin{\Vert} C_{33}^{-}\}}{(0,n_{z},-n_{x})}{0}{0}{(0,0,0)}{(0,0,0)}
  \MOOJointRow{\{E\mathbin{\Vert} C_{32}^{-}\}}{(0,-n_{z},-n_{x})}{0}{0}{(0,0,0)}{(0,0,0)}
  \MOOJointRow{\{E\mathbin{\Vert} C_{34}^{-}\}}{(0,-n_{z},n_{x})}{0}{0}{(0,0,0)}{(0,0,0)}
  \MOOJointRow{\{E\mathbin{\Vert} C_{2a}\}}{(0,n_{x},-n_{z})}{0}{0}{(0,0,0)}{(0,0,0)}
  \MOOJointRow{\{E\mathbin{\Vert} C_{2b}\}}{(0,-n_{x},-n_{z})}{0}{0}{(0,0,0)}{(0,0,0)}
  \MOOJointRow{\{E\mathbin{\Vert} C_{4z}^{-}\}}{(0,-n_{x},n_{z})}{0}{0}{(0,0,0)}{(0,0,0)}
  \MOOJointRow{\{E\mathbin{\Vert} C_{4z}^{+}\}}{(0,n_{x},n_{z})}{0}{0}{(0,0,0)}{(0,0,0)}
  \MOOJointRow{\{E\mathbin{\Vert} C_{4x}^{-}\}}{(n_{x},n_{z},0)}{0}{0}{(0,0,0)}{(0,0,0)}
  \MOOJointRow{\{E\mathbin{\Vert} C_{2d}\}}{(-n_{x},n_{z},0)}{0}{0}{(0,0,0)}{(0,0,0)}
  \MOOJointRow{\{E\mathbin{\Vert} C_{2f}\}}{(-n_{x},-n_{z},0)}{0}{0}{(0,0,0)}{(0,0,0)}
  \MOOJointRow{\{E\mathbin{\Vert} C_{4x}^{+}\}}{(n_{x},-n_{z},0)}{0}{0}{(0,0,0)}{(0,0,0)}
  \MOOJointRow{\{E\mathbin{\Vert} C_{4y}^{+}\}}{(n_{z},0,-n_{x})}{0}{0}{(0,0,0)}{(0,0,0)}
  \MOOJointRow{\{E\mathbin{\Vert} C_{2c}\}}{(n_{z},0,n_{x})}{0}{0}{(0,0,0)}{(0,0,0)}
  \MOOJointRow{\{E\mathbin{\Vert} C_{4y}^{-}\}}{(-n_{z},0,n_{x})}{0}{0}{(0,0,0)}{(0,0,0)}
  \MOOJointRow{\{E\mathbin{\Vert} C_{2e}\}}{(-n_{z},0,-n_{x})}{0}{0}{(0,0,0)}{(0,0,0)}
}
\MOOJointClass{24}{e}{\(G_{e}=\bigl\{\)\(\{E\mathbin{\Vert} E\}\),\allowbreak{} \(\{\Theta\mathbin{\Vert} I\}\),\allowbreak{} \(\{C_{2\perp}\Theta\mathbin{\Vert} C_{2c}\}\),\allowbreak{} \(\{C_{2\perp}\mathbin{\Vert} \sigma_{dc}\}\)\(\bigr\}\)}{
  \MOOJointRow{\{E\mathbin{\Vert} E\}}{(n_{x},n_{y},-n_{x})}{0}{0}{(0,0,0)}{(0,0,0)}
  \MOOJointRow{\{E\mathbin{\Vert} C_{2z}\}}{(-n_{x},-n_{y},-n_{x})}{0}{0}{(0,0,0)}{(0,0,0)}
  \MOOJointRow{\{E\mathbin{\Vert} C_{2y}\}}{(-n_{x},n_{y},n_{x})}{0}{0}{(0,0,0)}{(0,0,0)}
  \MOOJointRow{\{E\mathbin{\Vert} C_{2x}\}}{(n_{x},-n_{y},n_{x})}{0}{0}{(0,0,0)}{(0,0,0)}
  \MOOJointRow{\{E\mathbin{\Vert} C_{31}^{+}\}}{(-n_{x},n_{x},n_{y})}{0}{0}{(0,0,0)}{(0,0,0)}
  \MOOJointRow{\{E\mathbin{\Vert} C_{34}^{+}\}}{(-n_{x},-n_{x},-n_{y})}{0}{0}{(0,0,0)}{(0,0,0)}
  \MOOJointRow{\{E\mathbin{\Vert} C_{33}^{+}\}}{(n_{x},-n_{x},n_{y})}{0}{0}{(0,0,0)}{(0,0,0)}
  \MOOJointRow{\{E\mathbin{\Vert} C_{32}^{+}\}}{(n_{x},n_{x},-n_{y})}{0}{0}{(0,0,0)}{(0,0,0)}
  \MOOJointRow{\{E\mathbin{\Vert} C_{31}^{-}\}}{(n_{y},-n_{x},n_{x})}{0}{0}{(0,0,0)}{(0,0,0)}
  \MOOJointRow{\{E\mathbin{\Vert} C_{33}^{-}\}}{(-n_{y},-n_{x},-n_{x})}{0}{0}{(0,0,0)}{(0,0,0)}
  \MOOJointRow{\{E\mathbin{\Vert} C_{32}^{-}\}}{(n_{y},n_{x},-n_{x})}{0}{0}{(0,0,0)}{(0,0,0)}
  \MOOJointRow{\{E\mathbin{\Vert} C_{34}^{-}\}}{(-n_{y},n_{x},n_{x})}{0}{0}{(0,0,0)}{(0,0,0)}
  \MOOJointRow{\{E\mathbin{\Vert} C_{2a}\}}{(n_{y},n_{x},n_{x})}{0}{0}{(0,0,0)}{(0,0,0)}
  \MOOJointRow{\{E\mathbin{\Vert} C_{2b}\}}{(-n_{y},-n_{x},n_{x})}{0}{0}{(0,0,0)}{(0,0,0)}
  \MOOJointRow{\{E\mathbin{\Vert} C_{4z}^{-}\}}{(n_{y},-n_{x},-n_{x})}{0}{0}{(0,0,0)}{(0,0,0)}
  \MOOJointRow{\{E\mathbin{\Vert} C_{4z}^{+}\}}{(-n_{y},n_{x},-n_{x})}{0}{0}{(0,0,0)}{(0,0,0)}
  \MOOJointRow{\{E\mathbin{\Vert} C_{4x}^{-}\}}{(n_{x},-n_{x},-n_{y})}{0}{0}{(0,0,0)}{(0,0,0)}
  \MOOJointRow{\{E\mathbin{\Vert} C_{2d}\}}{(-n_{x},-n_{x},n_{y})}{0}{0}{(0,0,0)}{(0,0,0)}
  \MOOJointRow{\{E\mathbin{\Vert} C_{2f}\}}{(-n_{x},n_{x},-n_{y})}{0}{0}{(0,0,0)}{(0,0,0)}
  \MOOJointRow{\{E\mathbin{\Vert} C_{4x}^{+}\}}{(n_{x},n_{x},n_{y})}{0}{0}{(0,0,0)}{(0,0,0)}
  \MOOJointRow{\{E\mathbin{\Vert} C_{4y}^{+}\}}{(-n_{x},n_{y},-n_{x})}{0}{0}{(0,0,0)}{(0,0,0)}
  \MOOJointRow{\{E\mathbin{\Vert} C_{2c}\}}{(-n_{x},-n_{y},n_{x})}{0}{0}{(0,0,0)}{(0,0,0)}
  \MOOJointRow{\{E\mathbin{\Vert} C_{4y}^{-}\}}{(n_{x},n_{y},n_{x})}{0}{0}{(0,0,0)}{(0,0,0)}
  \MOOJointRow{\{E\mathbin{\Vert} C_{2e}\}}{(n_{x},-n_{y},-n_{x})}{0}{0}{(0,0,0)}{(0,0,0)}
}
\MOOJointClass{48}{f}{\(G_{f}=\bigl\{\)\(\{E\mathbin{\Vert} E\}\),\allowbreak{} \(\{\Theta\mathbin{\Vert} I\}\)\(\bigr\}\)}{
  \MOOJointRow{\{E\mathbin{\Vert} E\}}{(n_{x},n_{y},n_{z})}{0}{B}{(0,0,0)}{(0,0,0)}
  \MOOJointRow{\{E\mathbin{\Vert} C_{2z}\}}{(-n_{x},-n_{y},n_{z})}{0}{B}{(0,0,0)}{(0,0,0)}
  \MOOJointRow{\{E\mathbin{\Vert} C_{2y}\}}{(-n_{x},n_{y},-n_{z})}{0}{B}{(0,0,0)}{(0,0,0)}
  \MOOJointRow{\{E\mathbin{\Vert} C_{2x}\}}{(n_{x},-n_{y},-n_{z})}{0}{B}{(0,0,0)}{(0,0,0)}
  \MOOJointRow{\{E\mathbin{\Vert} C_{31}^{+}\}}{(n_{z},n_{x},n_{y})}{0}{B}{(0,0,0)}{(0,0,0)}
  \MOOJointRow{\{E\mathbin{\Vert} C_{34}^{+}\}}{(n_{z},-n_{x},-n_{y})}{0}{B}{(0,0,0)}{(0,0,0)}
  \MOOJointRow{\{E\mathbin{\Vert} C_{33}^{+}\}}{(-n_{z},-n_{x},n_{y})}{0}{B}{(0,0,0)}{(0,0,0)}
  \MOOJointRow{\{E\mathbin{\Vert} C_{32}^{+}\}}{(-n_{z},n_{x},-n_{y})}{0}{B}{(0,0,0)}{(0,0,0)}
  \MOOJointRow{\{E\mathbin{\Vert} C_{31}^{-}\}}{(n_{y},n_{z},n_{x})}{0}{B}{(0,0,0)}{(0,0,0)}
  \MOOJointRow{\{E\mathbin{\Vert} C_{33}^{-}\}}{(-n_{y},n_{z},-n_{x})}{0}{B}{(0,0,0)}{(0,0,0)}
  \MOOJointRow{\{E\mathbin{\Vert} C_{32}^{-}\}}{(n_{y},-n_{z},-n_{x})}{0}{B}{(0,0,0)}{(0,0,0)}
  \MOOJointRow{\{E\mathbin{\Vert} C_{34}^{-}\}}{(-n_{y},-n_{z},n_{x})}{0}{B}{(0,0,0)}{(0,0,0)}
  \MOOJointRow{\{E\mathbin{\Vert} C_{2a}\}}{(n_{y},n_{x},-n_{z})}{0}{B}{(0,0,0)}{(0,0,0)}
  \MOOJointRow{\{E\mathbin{\Vert} C_{2b}\}}{(-n_{y},-n_{x},-n_{z})}{0}{B}{(0,0,0)}{(0,0,0)}
  \MOOJointRow{\{E\mathbin{\Vert} C_{4z}^{-}\}}{(n_{y},-n_{x},n_{z})}{0}{B}{(0,0,0)}{(0,0,0)}
  \MOOJointRow{\{E\mathbin{\Vert} C_{4z}^{+}\}}{(-n_{y},n_{x},n_{z})}{0}{B}{(0,0,0)}{(0,0,0)}
  \MOOJointRow{\{E\mathbin{\Vert} C_{4x}^{-}\}}{(n_{x},n_{z},-n_{y})}{0}{B}{(0,0,0)}{(0,0,0)}
  \MOOJointRow{\{E\mathbin{\Vert} C_{2d}\}}{(-n_{x},n_{z},n_{y})}{0}{B}{(0,0,0)}{(0,0,0)}
  \MOOJointRow{\{E\mathbin{\Vert} C_{2f}\}}{(-n_{x},-n_{z},-n_{y})}{0}{B}{(0,0,0)}{(0,0,0)}
  \MOOJointRow{\{E\mathbin{\Vert} C_{4x}^{+}\}}{(n_{x},-n_{z},n_{y})}{0}{B}{(0,0,0)}{(0,0,0)}
  \MOOJointRow{\{E\mathbin{\Vert} C_{4y}^{+}\}}{(n_{z},n_{y},-n_{x})}{0}{B}{(0,0,0)}{(0,0,0)}
  \MOOJointRow{\{E\mathbin{\Vert} C_{2c}\}}{(n_{z},-n_{y},n_{x})}{0}{B}{(0,0,0)}{(0,0,0)}
  \MOOJointRow{\{E\mathbin{\Vert} C_{4y}^{-}\}}{(-n_{z},n_{y},n_{x})}{0}{B}{(0,0,0)}{(0,0,0)}
  \MOOJointRow{\{E\mathbin{\Vert} C_{2e}\}}{(-n_{z},-n_{y},-n_{x})}{0}{B}{(0,0,0)}{(0,0,0)}
  \MOOJointRow{\{C_{2\perp}\Theta\mathbin{\Vert} E\}}{(-n_{x},-n_{y},-n_{z})}{0}{-B}{(0,0,0)}{(0,0,0)}
  \MOOJointRow{\{C_{2\perp}\Theta\mathbin{\Vert} C_{2z}\}}{(n_{x},n_{y},-n_{z})}{0}{-B}{(0,0,0)}{(0,0,0)}
  \MOOJointRow{\{C_{2\perp}\Theta\mathbin{\Vert} C_{2y}\}}{(n_{x},-n_{y},n_{z})}{0}{-B}{(0,0,0)}{(0,0,0)}
  \MOOJointRow{\{C_{2\perp}\Theta\mathbin{\Vert} C_{2x}\}}{(-n_{x},n_{y},n_{z})}{0}{-B}{(0,0,0)}{(0,0,0)}
  \MOOJointRow{\{C_{2\perp}\Theta\mathbin{\Vert} C_{31}^{+}\}}{(-n_{z},-n_{x},-n_{y})}{0}{-B}{(0,0,0)}{(0,0,0)}
  \MOOJointRow{\{C_{2\perp}\Theta\mathbin{\Vert} C_{34}^{+}\}}{(-n_{z},n_{x},n_{y})}{0}{-B}{(0,0,0)}{(0,0,0)}
  \MOOJointRow{\{C_{2\perp}\Theta\mathbin{\Vert} C_{33}^{+}\}}{(n_{z},n_{x},-n_{y})}{0}{-B}{(0,0,0)}{(0,0,0)}
  \MOOJointRow{\{C_{2\perp}\Theta\mathbin{\Vert} C_{32}^{+}\}}{(n_{z},-n_{x},n_{y})}{0}{-B}{(0,0,0)}{(0,0,0)}
  \MOOJointRow{\{C_{2\perp}\Theta\mathbin{\Vert} C_{31}^{-}\}}{(-n_{y},-n_{z},-n_{x})}{0}{-B}{(0,0,0)}{(0,0,0)}
  \MOOJointRow{\{C_{2\perp}\Theta\mathbin{\Vert} C_{33}^{-}\}}{(n_{y},-n_{z},n_{x})}{0}{-B}{(0,0,0)}{(0,0,0)}
  \MOOJointRow{\{C_{2\perp}\Theta\mathbin{\Vert} C_{32}^{-}\}}{(-n_{y},n_{z},n_{x})}{0}{-B}{(0,0,0)}{(0,0,0)}
  \MOOJointRow{\{C_{2\perp}\Theta\mathbin{\Vert} C_{34}^{-}\}}{(n_{y},n_{z},-n_{x})}{0}{-B}{(0,0,0)}{(0,0,0)}
  \MOOJointRow{\{C_{2\perp}\Theta\mathbin{\Vert} C_{2a}\}}{(-n_{y},-n_{x},n_{z})}{0}{-B}{(0,0,0)}{(0,0,0)}
  \MOOJointRow{\{C_{2\perp}\Theta\mathbin{\Vert} C_{2b}\}}{(n_{y},n_{x},n_{z})}{0}{-B}{(0,0,0)}{(0,0,0)}
  \MOOJointRow{\{C_{2\perp}\Theta\mathbin{\Vert} C_{4z}^{-}\}}{(-n_{y},n_{x},-n_{z})}{0}{-B}{(0,0,0)}{(0,0,0)}
  \MOOJointRow{\{C_{2\perp}\Theta\mathbin{\Vert} C_{4z}^{+}\}}{(n_{y},-n_{x},-n_{z})}{0}{-B}{(0,0,0)}{(0,0,0)}
  \MOOJointRow{\{C_{2\perp}\Theta\mathbin{\Vert} C_{4x}^{-}\}}{(-n_{x},-n_{z},n_{y})}{0}{-B}{(0,0,0)}{(0,0,0)}
  \MOOJointRow{\{C_{2\perp}\Theta\mathbin{\Vert} C_{2d}\}}{(n_{x},-n_{z},-n_{y})}{0}{-B}{(0,0,0)}{(0,0,0)}
  \MOOJointRow{\{C_{2\perp}\Theta\mathbin{\Vert} C_{2f}\}}{(n_{x},n_{z},n_{y})}{0}{-B}{(0,0,0)}{(0,0,0)}
  \MOOJointRow{\{C_{2\perp}\Theta\mathbin{\Vert} C_{4x}^{+}\}}{(-n_{x},n_{z},-n_{y})}{0}{-B}{(0,0,0)}{(0,0,0)}
  \MOOJointRow{\{C_{2\perp}\Theta\mathbin{\Vert} C_{4y}^{+}\}}{(-n_{z},-n_{y},n_{x})}{0}{-B}{(0,0,0)}{(0,0,0)}
  \MOOJointRow{\{C_{2\perp}\Theta\mathbin{\Vert} C_{2c}\}}{(-n_{z},n_{y},-n_{x})}{0}{-B}{(0,0,0)}{(0,0,0)}
  \MOOJointRow{\{C_{2\perp}\Theta\mathbin{\Vert} C_{4y}^{-}\}}{(n_{z},-n_{y},-n_{x})}{0}{-B}{(0,0,0)}{(0,0,0)}
  \MOOJointRow{\{C_{2\perp}\Theta\mathbin{\Vert} C_{2e}\}}{(n_{z},n_{y},n_{x})}{0}{-B}{(0,0,0)}{(0,0,0)}
}
\MOOJointEndTable

\MOOJointTable{Wyckoff MOOs and tensorial forms for \mbox{\texttt{221.1.2.3.L}}, \mbox{\texttt{222.1.2.3.L}}, \mbox{\texttt{223.1.2.3.L}}, \mbox{\texttt{224.1.2.3.L}}, \mbox{\texttt{225.1.2.3.L}}, \mbox{\texttt{226.1.2.3.L}}, \mbox{\texttt{227.1.2.3.L}}, \mbox{\texttt{228.1.2.3.L}}, \mbox{\texttt{229.1.2.3.L}}, \mbox{\texttt{230.1.2.3.L}}}{tab:magnetic-orientation-173,tab:moo-responses-173}
\MOOJointClass{6}{a}{\(G_{a}=\bigl\{\)\(\{E\mathbin{\Vert} E\}\),\allowbreak{} \(\{E\mathbin{\Vert} C_{2y}\}\),\allowbreak{} \(\{E\mathbin{\Vert} I\}\),\allowbreak{} \(\{E\mathbin{\Vert} \sigma_{y}\}\),\allowbreak{} \(\{\Theta\mathbin{\Vert} C_{4y}^{+}\}\),\allowbreak{} \(\{\Theta\mathbin{\Vert} C_{4y}^{-}\}\),\allowbreak{} \(\{\Theta\mathbin{\Vert} S_{4y}^{-}\}\),\allowbreak{} \(\{\Theta\mathbin{\Vert} S_{4y}^{+}\}\),\allowbreak{} \(\{C_{2\perp}\Theta\mathbin{\Vert} C_{2z}\}\),\allowbreak{} \(\{C_{2\perp}\Theta\mathbin{\Vert} C_{2x}\}\),\allowbreak{} \(\{C_{2\perp}\Theta\mathbin{\Vert} \sigma_{z}\}\),\allowbreak{} \(\{C_{2\perp}\Theta\mathbin{\Vert} \sigma_{x}\}\),\allowbreak{} \(\{C_{2\perp}\mathbin{\Vert} C_{2c}\}\),\allowbreak{} \(\{C_{2\perp}\mathbin{\Vert} C_{2e}\}\),\allowbreak{} \(\{C_{2\perp}\mathbin{\Vert} \sigma_{dc}\}\),\allowbreak{} \(\{C_{2\perp}\mathbin{\Vert} \sigma_{de}\}\)\(\bigr\}\)}{
  \MOOJointRow{\{E\mathbin{\Vert} E\}}{(0,1,0)}{0}{0}{(0,0,0)}{(0,0,0)}
  \MOOJointRow{\{E\mathbin{\Vert} C_{2z}\}}{(0,-1,0)}{0}{0}{(0,0,0)}{(0,0,0)}
  \MOOJointRow{\{E\mathbin{\Vert} C_{31}^{+}\}}{(0,0,1)}{0}{0}{(0,0,0)}{(0,0,0)}
  \MOOJointRow{\{E\mathbin{\Vert} C_{34}^{+}\}}{(0,0,-1)}{0}{0}{(0,0,0)}{(0,0,0)}
  \MOOJointRow{\{E\mathbin{\Vert} C_{31}^{-}\}}{(1,0,0)}{0}{0}{(0,0,0)}{(0,0,0)}
  \MOOJointRow{\{E\mathbin{\Vert} C_{33}^{-}\}}{(-1,0,0)}{0}{0}{(0,0,0)}{(0,0,0)}
}
\MOOJointClass{8}{b}{\(G_{b}=\bigl\{\)\(\{E\mathbin{\Vert} E\}\),\allowbreak{} \(\{E\mathbin{\Vert} C_{34}^{+}\}\),\allowbreak{} \(\{E\mathbin{\Vert} C_{34}^{-}\}\),\allowbreak{} \(\{E\mathbin{\Vert} I\}\),\allowbreak{} \(\{E\mathbin{\Vert} S_{64}^{-}\}\),\allowbreak{} \(\{E\mathbin{\Vert} S_{64}^{+}\}\),\allowbreak{} \(\{C_{2\perp}\mathbin{\Vert} C_{2a}\}\),\allowbreak{} \(\{C_{2\perp}\mathbin{\Vert} C_{2d}\}\),\allowbreak{} \(\{C_{2\perp}\mathbin{\Vert} C_{2e}\}\),\allowbreak{} \(\{C_{2\perp}\mathbin{\Vert} \sigma_{da}\}\),\allowbreak{} \(\{C_{2\perp}\mathbin{\Vert} \sigma_{dd}\}\),\allowbreak{} \(\{C_{2\perp}\mathbin{\Vert} \sigma_{de}\}\)\(\bigr\}\)}{
  \MOOJointRow{\{E\mathbin{\Vert} E\}}{(1,-1,1)}{0}{0}{(0,0,0)}{(0,0,0)}
  \MOOJointRow{\{E\mathbin{\Vert} C_{2z}\}}{(-1,1,1)}{0}{0}{(0,0,0)}{(0,0,0)}
  \MOOJointRow{\{E\mathbin{\Vert} C_{2y}\}}{(-1,-1,-1)}{0}{0}{(0,0,0)}{(0,0,0)}
  \MOOJointRow{\{E\mathbin{\Vert} C_{2x}\}}{(1,1,-1)}{0}{0}{(0,0,0)}{(0,0,0)}
  \MOOJointRow{\{\Theta\mathbin{\Vert} C_{2a}\}}{(-1,1,-1)}{0}{0}{(0,0,0)}{(0,0,0)}
  \MOOJointRow{\{\Theta\mathbin{\Vert} C_{2b}\}}{(1,-1,-1)}{0}{0}{(0,0,0)}{(0,0,0)}
  \MOOJointRow{\{\Theta\mathbin{\Vert} C_{4z}^{-}\}}{(-1,-1,1)}{0}{0}{(0,0,0)}{(0,0,0)}
  \MOOJointRow{\{\Theta\mathbin{\Vert} C_{4z}^{+}\}}{(1,1,1)}{0}{0}{(0,0,0)}{(0,0,0)}
}
\MOOJointClass{12}{c}{\(G_{c}=\bigl\{\)\(\{E\mathbin{\Vert} E\}\),\allowbreak{} \(\{E\mathbin{\Vert} I\}\),\allowbreak{} \(\{\Theta\mathbin{\Vert} C_{2c}\}\),\allowbreak{} \(\{\Theta\mathbin{\Vert} \sigma_{dc}\}\),\allowbreak{} \(\{C_{2\perp}\Theta\mathbin{\Vert} C_{2y}\}\),\allowbreak{} \(\{C_{2\perp}\Theta\mathbin{\Vert} \sigma_{y}\}\),\allowbreak{} \(\{C_{2\perp}\mathbin{\Vert} C_{2e}\}\),\allowbreak{} \(\{C_{2\perp}\mathbin{\Vert} \sigma_{de}\}\)\(\bigr\}\)}{
  \MOOJointRow{\{E\mathbin{\Vert} E\}}{(1,0,1)}{0}{0}{(0,0,0)}{(-M_{1},0,M_{1})}
  \MOOJointRow{\{E\mathbin{\Vert} C_{2z}\}}{(-1,0,1)}{0}{0}{(0,0,0)}{(M_{1},0,M_{1})}
  \MOOJointRow{\{E\mathbin{\Vert} C_{2y}\}}{(-1,0,-1)}{0}{0}{(0,0,0)}{(M_{1},0,-M_{1})}
  \MOOJointRow{\{E\mathbin{\Vert} C_{2x}\}}{(1,0,-1)}{0}{0}{(0,0,0)}{(-M_{1},0,-M_{1})}
  \MOOJointRow{\{E\mathbin{\Vert} C_{31}^{+}\}}{(1,1,0)}{0}{0}{(0,0,0)}{(M_{1},-M_{1},0)}
  \MOOJointRow{\{E\mathbin{\Vert} C_{34}^{+}\}}{(1,-1,0)}{0}{0}{(0,0,0)}{(M_{1},M_{1},0)}
  \MOOJointRow{\{E\mathbin{\Vert} C_{33}^{+}\}}{(-1,-1,0)}{0}{0}{(0,0,0)}{(-M_{1},M_{1},0)}
  \MOOJointRow{\{E\mathbin{\Vert} C_{32}^{+}\}}{(-1,1,0)}{0}{0}{(0,0,0)}{(-M_{1},-M_{1},0)}
  \MOOJointRow{\{E\mathbin{\Vert} C_{31}^{-}\}}{(0,1,1)}{0}{0}{(0,0,0)}{(0,M_{1},-M_{1})}
  \MOOJointRow{\{E\mathbin{\Vert} C_{33}^{-}\}}{(0,1,-1)}{0}{0}{(0,0,0)}{(0,M_{1},M_{1})}
  \MOOJointRow{\{E\mathbin{\Vert} C_{32}^{-}\}}{(0,-1,-1)}{0}{0}{(0,0,0)}{(0,-M_{1},M_{1})}
  \MOOJointRow{\{E\mathbin{\Vert} C_{34}^{-}\}}{(0,-1,1)}{0}{0}{(0,0,0)}{(0,-M_{1},-M_{1})}
}
\MOOJointClass{24}{d}{\(G_{d}=\bigl\{\)\(\{E\mathbin{\Vert} E\}\),\allowbreak{} \(\{E\mathbin{\Vert} I\}\),\allowbreak{} \(\{C_{2\perp}\Theta\mathbin{\Vert} C_{2y}\}\),\allowbreak{} \(\{C_{2\perp}\Theta\mathbin{\Vert} \sigma_{y}\}\)\(\bigr\}\)}{
  \MOOJointRow{\{E\mathbin{\Vert} E\}}{(n_{x},0,n_{z})}{0}{0}{(0,0,0)}{(M_{2},0,M_{1})}
  \MOOJointRow{\{E\mathbin{\Vert} C_{2z}\}}{(-n_{x},0,n_{z})}{0}{0}{(0,0,0)}{(-M_{2},0,M_{1})}
  \MOOJointRow{\{E\mathbin{\Vert} C_{2y}\}}{(-n_{x},0,-n_{z})}{0}{0}{(0,0,0)}{(-M_{2},0,-M_{1})}
  \MOOJointRow{\{E\mathbin{\Vert} C_{2x}\}}{(n_{x},0,-n_{z})}{0}{0}{(0,0,0)}{(M_{2},0,-M_{1})}
  \MOOJointRow{\{E\mathbin{\Vert} C_{31}^{+}\}}{(n_{z},n_{x},0)}{0}{0}{(0,0,0)}{(M_{1},M_{2},0)}
  \MOOJointRow{\{E\mathbin{\Vert} C_{34}^{+}\}}{(n_{z},-n_{x},0)}{0}{0}{(0,0,0)}{(M_{1},-M_{2},0)}
  \MOOJointRow{\{E\mathbin{\Vert} C_{33}^{+}\}}{(-n_{z},-n_{x},0)}{0}{0}{(0,0,0)}{(-M_{1},-M_{2},0)}
  \MOOJointRow{\{E\mathbin{\Vert} C_{32}^{+}\}}{(-n_{z},n_{x},0)}{0}{0}{(0,0,0)}{(-M_{1},M_{2},0)}
  \MOOJointRow{\{E\mathbin{\Vert} C_{31}^{-}\}}{(0,n_{z},n_{x})}{0}{0}{(0,0,0)}{(0,M_{1},M_{2})}
  \MOOJointRow{\{E\mathbin{\Vert} C_{33}^{-}\}}{(0,n_{z},-n_{x})}{0}{0}{(0,0,0)}{(0,M_{1},-M_{2})}
  \MOOJointRow{\{E\mathbin{\Vert} C_{32}^{-}\}}{(0,-n_{z},-n_{x})}{0}{0}{(0,0,0)}{(0,-M_{1},-M_{2})}
  \MOOJointRow{\{E\mathbin{\Vert} C_{34}^{-}\}}{(0,-n_{z},n_{x})}{0}{0}{(0,0,0)}{(0,-M_{1},M_{2})}
  \MOOJointRow{\{\Theta\mathbin{\Vert} C_{2a}\}}{(0,n_{x},-n_{z})}{0}{0}{(0,0,0)}{(0,-M_{2},M_{1})}
  \MOOJointRow{\{\Theta\mathbin{\Vert} C_{2b}\}}{(0,-n_{x},-n_{z})}{0}{0}{(0,0,0)}{(0,M_{2},M_{1})}
  \MOOJointRow{\{\Theta\mathbin{\Vert} C_{4z}^{-}\}}{(0,-n_{x},n_{z})}{0}{0}{(0,0,0)}{(0,M_{2},-M_{1})}
  \MOOJointRow{\{\Theta\mathbin{\Vert} C_{4z}^{+}\}}{(0,n_{x},n_{z})}{0}{0}{(0,0,0)}{(0,-M_{2},-M_{1})}
  \MOOJointRow{\{\Theta\mathbin{\Vert} C_{4x}^{-}\}}{(n_{x},n_{z},0)}{0}{0}{(0,0,0)}{(-M_{2},-M_{1},0)}
  \MOOJointRow{\{\Theta\mathbin{\Vert} C_{2d}\}}{(-n_{x},n_{z},0)}{0}{0}{(0,0,0)}{(M_{2},-M_{1},0)}
  \MOOJointRow{\{\Theta\mathbin{\Vert} C_{2f}\}}{(-n_{x},-n_{z},0)}{0}{0}{(0,0,0)}{(M_{2},M_{1},0)}
  \MOOJointRow{\{\Theta\mathbin{\Vert} C_{4x}^{+}\}}{(n_{x},-n_{z},0)}{0}{0}{(0,0,0)}{(-M_{2},M_{1},0)}
  \MOOJointRow{\{\Theta\mathbin{\Vert} C_{4y}^{+}\}}{(n_{z},0,-n_{x})}{0}{0}{(0,0,0)}{(-M_{1},0,M_{2})}
  \MOOJointRow{\{\Theta\mathbin{\Vert} C_{2c}\}}{(n_{z},0,n_{x})}{0}{0}{(0,0,0)}{(-M_{1},0,-M_{2})}
  \MOOJointRow{\{\Theta\mathbin{\Vert} C_{4y}^{-}\}}{(-n_{z},0,n_{x})}{0}{0}{(0,0,0)}{(M_{1},0,-M_{2})}
  \MOOJointRow{\{\Theta\mathbin{\Vert} C_{2e}\}}{(-n_{z},0,-n_{x})}{0}{0}{(0,0,0)}{(M_{1},0,M_{2})}
}
\MOOJointClass{24}{e}{\(G_{e}=\bigl\{\)\(\{E\mathbin{\Vert} E\}\),\allowbreak{} \(\{E\mathbin{\Vert} I\}\),\allowbreak{} \(\{C_{2\perp}\mathbin{\Vert} C_{2c}\}\),\allowbreak{} \(\{C_{2\perp}\mathbin{\Vert} \sigma_{dc}\}\)\(\bigr\}\)}{
  \MOOJointRow{\{E\mathbin{\Vert} E\}}{(n_{x},n_{y},-n_{x})}{0}{0}{(0,0,0)}{(M_{1},0,M_{1})}
  \MOOJointRow{\{E\mathbin{\Vert} C_{2z}\}}{(-n_{x},-n_{y},-n_{x})}{0}{0}{(0,0,0)}{(-M_{1},0,M_{1})}
  \MOOJointRow{\{E\mathbin{\Vert} C_{2y}\}}{(-n_{x},n_{y},n_{x})}{0}{0}{(0,0,0)}{(-M_{1},0,-M_{1})}
  \MOOJointRow{\{E\mathbin{\Vert} C_{2x}\}}{(n_{x},-n_{y},n_{x})}{0}{0}{(0,0,0)}{(M_{1},0,-M_{1})}
  \MOOJointRow{\{E\mathbin{\Vert} C_{31}^{+}\}}{(-n_{x},n_{x},n_{y})}{0}{0}{(0,0,0)}{(M_{1},M_{1},0)}
  \MOOJointRow{\{E\mathbin{\Vert} C_{34}^{+}\}}{(-n_{x},-n_{x},-n_{y})}{0}{0}{(0,0,0)}{(M_{1},-M_{1},0)}
  \MOOJointRow{\{E\mathbin{\Vert} C_{33}^{+}\}}{(n_{x},-n_{x},n_{y})}{0}{0}{(0,0,0)}{(-M_{1},-M_{1},0)}
  \MOOJointRow{\{E\mathbin{\Vert} C_{32}^{+}\}}{(n_{x},n_{x},-n_{y})}{0}{0}{(0,0,0)}{(-M_{1},M_{1},0)}
  \MOOJointRow{\{E\mathbin{\Vert} C_{31}^{-}\}}{(n_{y},-n_{x},n_{x})}{0}{0}{(0,0,0)}{(0,M_{1},M_{1})}
  \MOOJointRow{\{E\mathbin{\Vert} C_{33}^{-}\}}{(-n_{y},-n_{x},-n_{x})}{0}{0}{(0,0,0)}{(0,M_{1},-M_{1})}
  \MOOJointRow{\{E\mathbin{\Vert} C_{32}^{-}\}}{(n_{y},n_{x},-n_{x})}{0}{0}{(0,0,0)}{(0,-M_{1},-M_{1})}
  \MOOJointRow{\{E\mathbin{\Vert} C_{34}^{-}\}}{(-n_{y},n_{x},n_{x})}{0}{0}{(0,0,0)}{(0,-M_{1},M_{1})}
  \MOOJointRow{\{\Theta\mathbin{\Vert} C_{2a}\}}{(n_{y},n_{x},n_{x})}{0}{0}{(0,0,0)}{(0,-M_{1},M_{1})}
  \MOOJointRow{\{\Theta\mathbin{\Vert} C_{2b}\}}{(-n_{y},-n_{x},n_{x})}{0}{0}{(0,0,0)}{(0,M_{1},M_{1})}
  \MOOJointRow{\{\Theta\mathbin{\Vert} C_{4z}^{-}\}}{(n_{y},-n_{x},-n_{x})}{0}{0}{(0,0,0)}{(0,M_{1},-M_{1})}
  \MOOJointRow{\{\Theta\mathbin{\Vert} C_{4z}^{+}\}}{(-n_{y},n_{x},-n_{x})}{0}{0}{(0,0,0)}{(0,-M_{1},-M_{1})}
  \MOOJointRow{\{\Theta\mathbin{\Vert} C_{4x}^{-}\}}{(n_{x},-n_{x},-n_{y})}{0}{0}{(0,0,0)}{(-M_{1},-M_{1},0)}
  \MOOJointRow{\{\Theta\mathbin{\Vert} C_{2d}\}}{(-n_{x},-n_{x},n_{y})}{0}{0}{(0,0,0)}{(M_{1},-M_{1},0)}
  \MOOJointRow{\{\Theta\mathbin{\Vert} C_{2f}\}}{(-n_{x},n_{x},-n_{y})}{0}{0}{(0,0,0)}{(M_{1},M_{1},0)}
  \MOOJointRow{\{\Theta\mathbin{\Vert} C_{4x}^{+}\}}{(n_{x},n_{x},n_{y})}{0}{0}{(0,0,0)}{(-M_{1},M_{1},0)}
  \MOOJointRow{\{\Theta\mathbin{\Vert} C_{4y}^{+}\}}{(-n_{x},n_{y},-n_{x})}{0}{0}{(0,0,0)}{(-M_{1},0,M_{1})}
  \MOOJointRow{\{\Theta\mathbin{\Vert} C_{2c}\}}{(-n_{x},-n_{y},n_{x})}{0}{0}{(0,0,0)}{(-M_{1},0,-M_{1})}
  \MOOJointRow{\{\Theta\mathbin{\Vert} C_{4y}^{-}\}}{(n_{x},n_{y},n_{x})}{0}{0}{(0,0,0)}{(M_{1},0,-M_{1})}
  \MOOJointRow{\{\Theta\mathbin{\Vert} C_{2e}\}}{(n_{x},-n_{y},-n_{x})}{0}{0}{(0,0,0)}{(M_{1},0,M_{1})}
}
\MOOJointClass{48}{f}{\(G_{f}=\bigl\{\)\(\{E\mathbin{\Vert} E\}\),\allowbreak{} \(\{E\mathbin{\Vert} I\}\)\(\bigr\}\)}{
  \MOOJointRow{\{E\mathbin{\Vert} E\}}{(n_{x},n_{y},n_{z})}{0}{0}{(0,0,0)}{(M_{3},M_{2},M_{1})}
  \MOOJointRow{\{E\mathbin{\Vert} C_{2z}\}}{(-n_{x},-n_{y},n_{z})}{0}{0}{(0,0,0)}{(-M_{3},-M_{2},M_{1})}
  \MOOJointRow{\{E\mathbin{\Vert} C_{2y}\}}{(-n_{x},n_{y},-n_{z})}{0}{0}{(0,0,0)}{(-M_{3},M_{2},-M_{1})}
  \MOOJointRow{\{E\mathbin{\Vert} C_{2x}\}}{(n_{x},-n_{y},-n_{z})}{0}{0}{(0,0,0)}{(M_{3},-M_{2},-M_{1})}
  \MOOJointRow{\{E\mathbin{\Vert} C_{31}^{+}\}}{(n_{z},n_{x},n_{y})}{0}{0}{(0,0,0)}{(M_{1},M_{3},M_{2})}
  \MOOJointRow{\{E\mathbin{\Vert} C_{34}^{+}\}}{(n_{z},-n_{x},-n_{y})}{0}{0}{(0,0,0)}{(M_{1},-M_{3},-M_{2})}
  \MOOJointRow{\{E\mathbin{\Vert} C_{33}^{+}\}}{(-n_{z},-n_{x},n_{y})}{0}{0}{(0,0,0)}{(-M_{1},-M_{3},M_{2})}
  \MOOJointRow{\{E\mathbin{\Vert} C_{32}^{+}\}}{(-n_{z},n_{x},-n_{y})}{0}{0}{(0,0,0)}{(-M_{1},M_{3},-M_{2})}
  \MOOJointRow{\{E\mathbin{\Vert} C_{31}^{-}\}}{(n_{y},n_{z},n_{x})}{0}{0}{(0,0,0)}{(M_{2},M_{1},M_{3})}
  \MOOJointRow{\{E\mathbin{\Vert} C_{33}^{-}\}}{(-n_{y},n_{z},-n_{x})}{0}{0}{(0,0,0)}{(-M_{2},M_{1},-M_{3})}
  \MOOJointRow{\{E\mathbin{\Vert} C_{32}^{-}\}}{(n_{y},-n_{z},-n_{x})}{0}{0}{(0,0,0)}{(M_{2},-M_{1},-M_{3})}
  \MOOJointRow{\{E\mathbin{\Vert} C_{34}^{-}\}}{(-n_{y},-n_{z},n_{x})}{0}{0}{(0,0,0)}{(-M_{2},-M_{1},M_{3})}
  \MOOJointRow{\{\Theta\mathbin{\Vert} C_{2a}\}}{(n_{y},n_{x},-n_{z})}{0}{0}{(0,0,0)}{(-M_{2},-M_{3},M_{1})}
  \MOOJointRow{\{\Theta\mathbin{\Vert} C_{2b}\}}{(-n_{y},-n_{x},-n_{z})}{0}{0}{(0,0,0)}{(M_{2},M_{3},M_{1})}
  \MOOJointRow{\{\Theta\mathbin{\Vert} C_{4z}^{-}\}}{(n_{y},-n_{x},n_{z})}{0}{0}{(0,0,0)}{(-M_{2},M_{3},-M_{1})}
  \MOOJointRow{\{\Theta\mathbin{\Vert} C_{4z}^{+}\}}{(-n_{y},n_{x},n_{z})}{0}{0}{(0,0,0)}{(M_{2},-M_{3},-M_{1})}
  \MOOJointRow{\{\Theta\mathbin{\Vert} C_{4x}^{-}\}}{(n_{x},n_{z},-n_{y})}{0}{0}{(0,0,0)}{(-M_{3},-M_{1},M_{2})}
  \MOOJointRow{\{\Theta\mathbin{\Vert} C_{2d}\}}{(-n_{x},n_{z},n_{y})}{0}{0}{(0,0,0)}{(M_{3},-M_{1},-M_{2})}
  \MOOJointRow{\{\Theta\mathbin{\Vert} C_{2f}\}}{(-n_{x},-n_{z},-n_{y})}{0}{0}{(0,0,0)}{(M_{3},M_{1},M_{2})}
  \MOOJointRow{\{\Theta\mathbin{\Vert} C_{4x}^{+}\}}{(n_{x},-n_{z},n_{y})}{0}{0}{(0,0,0)}{(-M_{3},M_{1},-M_{2})}
  \MOOJointRow{\{\Theta\mathbin{\Vert} C_{4y}^{+}\}}{(n_{z},n_{y},-n_{x})}{0}{0}{(0,0,0)}{(-M_{1},-M_{2},M_{3})}
  \MOOJointRow{\{\Theta\mathbin{\Vert} C_{2c}\}}{(n_{z},-n_{y},n_{x})}{0}{0}{(0,0,0)}{(-M_{1},M_{2},-M_{3})}
  \MOOJointRow{\{\Theta\mathbin{\Vert} C_{4y}^{-}\}}{(-n_{z},n_{y},n_{x})}{0}{0}{(0,0,0)}{(M_{1},-M_{2},-M_{3})}
  \MOOJointRow{\{\Theta\mathbin{\Vert} C_{2e}\}}{(-n_{z},-n_{y},-n_{x})}{0}{0}{(0,0,0)}{(M_{1},M_{2},M_{3})}
  \MOOJointRow{\{C_{2\perp}\Theta\mathbin{\Vert} E\}}{(-n_{x},-n_{y},-n_{z})}{0}{0}{(0,0,0)}{(-M_{3},-M_{2},-M_{1})}
  \MOOJointRow{\{C_{2\perp}\Theta\mathbin{\Vert} C_{2z}\}}{(n_{x},n_{y},-n_{z})}{0}{0}{(0,0,0)}{(M_{3},M_{2},-M_{1})}
  \MOOJointRow{\{C_{2\perp}\Theta\mathbin{\Vert} C_{2y}\}}{(n_{x},-n_{y},n_{z})}{0}{0}{(0,0,0)}{(M_{3},-M_{2},M_{1})}
  \MOOJointRow{\{C_{2\perp}\Theta\mathbin{\Vert} C_{2x}\}}{(-n_{x},n_{y},n_{z})}{0}{0}{(0,0,0)}{(-M_{3},M_{2},M_{1})}
  \MOOJointRow{\{C_{2\perp}\Theta\mathbin{\Vert} C_{31}^{+}\}}{(-n_{z},-n_{x},-n_{y})}{0}{0}{(0,0,0)}{(-M_{1},-M_{3},-M_{2})}
  \MOOJointRow{\{C_{2\perp}\Theta\mathbin{\Vert} C_{34}^{+}\}}{(-n_{z},n_{x},n_{y})}{0}{0}{(0,0,0)}{(-M_{1},M_{3},M_{2})}
  \MOOJointRow{\{C_{2\perp}\Theta\mathbin{\Vert} C_{33}^{+}\}}{(n_{z},n_{x},-n_{y})}{0}{0}{(0,0,0)}{(M_{1},M_{3},-M_{2})}
  \MOOJointRow{\{C_{2\perp}\Theta\mathbin{\Vert} C_{32}^{+}\}}{(n_{z},-n_{x},n_{y})}{0}{0}{(0,0,0)}{(M_{1},-M_{3},M_{2})}
  \MOOJointRow{\{C_{2\perp}\Theta\mathbin{\Vert} C_{31}^{-}\}}{(-n_{y},-n_{z},-n_{x})}{0}{0}{(0,0,0)}{(-M_{2},-M_{1},-M_{3})}
  \MOOJointRow{\{C_{2\perp}\Theta\mathbin{\Vert} C_{33}^{-}\}}{(n_{y},-n_{z},n_{x})}{0}{0}{(0,0,0)}{(M_{2},-M_{1},M_{3})}
  \MOOJointRow{\{C_{2\perp}\Theta\mathbin{\Vert} C_{32}^{-}\}}{(-n_{y},n_{z},n_{x})}{0}{0}{(0,0,0)}{(-M_{2},M_{1},M_{3})}
  \MOOJointRow{\{C_{2\perp}\Theta\mathbin{\Vert} C_{34}^{-}\}}{(n_{y},n_{z},-n_{x})}{0}{0}{(0,0,0)}{(M_{2},M_{1},-M_{3})}
  \MOOJointRow{\{C_{2\perp}\mathbin{\Vert} C_{2a}\}}{(-n_{y},-n_{x},n_{z})}{0}{0}{(0,0,0)}{(M_{2},M_{3},-M_{1})}
  \MOOJointRow{\{C_{2\perp}\mathbin{\Vert} C_{2b}\}}{(n_{y},n_{x},n_{z})}{0}{0}{(0,0,0)}{(-M_{2},-M_{3},-M_{1})}
  \MOOJointRow{\{C_{2\perp}\mathbin{\Vert} C_{4z}^{-}\}}{(-n_{y},n_{x},-n_{z})}{0}{0}{(0,0,0)}{(M_{2},-M_{3},M_{1})}
  \MOOJointRow{\{C_{2\perp}\mathbin{\Vert} C_{4z}^{+}\}}{(n_{y},-n_{x},-n_{z})}{0}{0}{(0,0,0)}{(-M_{2},M_{3},M_{1})}
  \MOOJointRow{\{C_{2\perp}\mathbin{\Vert} C_{4x}^{-}\}}{(-n_{x},-n_{z},n_{y})}{0}{0}{(0,0,0)}{(M_{3},M_{1},-M_{2})}
  \MOOJointRow{\{C_{2\perp}\mathbin{\Vert} C_{2d}\}}{(n_{x},-n_{z},-n_{y})}{0}{0}{(0,0,0)}{(-M_{3},M_{1},M_{2})}
  \MOOJointRow{\{C_{2\perp}\mathbin{\Vert} C_{2f}\}}{(n_{x},n_{z},n_{y})}{0}{0}{(0,0,0)}{(-M_{3},-M_{1},-M_{2})}
  \MOOJointRow{\{C_{2\perp}\mathbin{\Vert} C_{4x}^{+}\}}{(-n_{x},n_{z},-n_{y})}{0}{0}{(0,0,0)}{(M_{3},-M_{1},M_{2})}
  \MOOJointRow{\{C_{2\perp}\mathbin{\Vert} C_{4y}^{+}\}}{(-n_{z},-n_{y},n_{x})}{0}{0}{(0,0,0)}{(M_{1},M_{2},-M_{3})}
  \MOOJointRow{\{C_{2\perp}\mathbin{\Vert} C_{2c}\}}{(-n_{z},n_{y},-n_{x})}{0}{0}{(0,0,0)}{(M_{1},-M_{2},M_{3})}
  \MOOJointRow{\{C_{2\perp}\mathbin{\Vert} C_{4y}^{-}\}}{(n_{z},-n_{y},-n_{x})}{0}{0}{(0,0,0)}{(-M_{1},M_{2},M_{3})}
  \MOOJointRow{\{C_{2\perp}\mathbin{\Vert} C_{2e}\}}{(n_{z},n_{y},n_{x})}{0}{0}{(0,0,0)}{(-M_{1},-M_{2},-M_{3})}
}
\MOOJointEndTable

\MOOJointTable{Wyckoff MOOs and tensorial forms for \mbox{\texttt{221.2.1.1.L}}, \mbox{\texttt{221.2.1.2.L}}, \mbox{\texttt{224.2.1.1.L}}, \mbox{\texttt{224.2.1.2.L}}, \mbox{\texttt{229.2.1.1.L}}, \mbox{\texttt{229.2.1.2.L}}, \mbox{\texttt{229.2.1.3.L}}, \mbox{\texttt{229.2.1.4.L}}}{tab:magnetic-orientation-174,tab:moo-responses-174}
\MOOJointClass{6}{a}{\(G_{a}=\bigl\{\)\(\{E\mathbin{\Vert} E\}\),\allowbreak{} \(\{E\mathbin{\Vert} C_{2y}\}\),\allowbreak{} \(\{E\mathbin{\Vert} C_{4y}^{+}\}\),\allowbreak{} \(\{E\mathbin{\Vert} C_{4y}^{-}\}\),\allowbreak{} \(\{E\mathbin{\Vert} I\}\),\allowbreak{} \(\{E\mathbin{\Vert} \sigma_{y}\}\),\allowbreak{} \(\{E\mathbin{\Vert} S_{4y}^{-}\}\),\allowbreak{} \(\{E\mathbin{\Vert} S_{4y}^{+}\}\),\allowbreak{} \(\{\Theta\mathbin{\Vert} E\}\),\allowbreak{} \(\{\Theta\mathbin{\Vert} C_{2y}\}\),\allowbreak{} \(\{\Theta\mathbin{\Vert} C_{4y}^{+}\}\),\allowbreak{} \(\{\Theta\mathbin{\Vert} C_{4y}^{-}\}\),\allowbreak{} \(\{\Theta\mathbin{\Vert} I\}\),\allowbreak{} \(\{\Theta\mathbin{\Vert} \sigma_{y}\}\),\allowbreak{} \(\{\Theta\mathbin{\Vert} S_{4y}^{-}\}\),\allowbreak{} \(\{\Theta\mathbin{\Vert} S_{4y}^{+}\}\),\allowbreak{} \(\{C_{2\perp}\Theta\mathbin{\Vert} C_{2z}\}\),\allowbreak{} \(\{C_{2\perp}\Theta\mathbin{\Vert} C_{2x}\}\),\allowbreak{} \(\{C_{2\perp}\Theta\mathbin{\Vert} C_{2c}\}\),\allowbreak{} \(\{C_{2\perp}\Theta\mathbin{\Vert} C_{2e}\}\),\allowbreak{} \(\{C_{2\perp}\Theta\mathbin{\Vert} \sigma_{z}\}\),\allowbreak{} \(\{C_{2\perp}\Theta\mathbin{\Vert} \sigma_{x}\}\),\allowbreak{} \(\{C_{2\perp}\Theta\mathbin{\Vert} \sigma_{dc}\}\),\allowbreak{} \(\{C_{2\perp}\Theta\mathbin{\Vert} \sigma_{de}\}\),\allowbreak{} \(\{C_{2\perp}\mathbin{\Vert} C_{2z}\}\),\allowbreak{} \(\{C_{2\perp}\mathbin{\Vert} C_{2x}\}\),\allowbreak{} \(\{C_{2\perp}\mathbin{\Vert} C_{2c}\}\),\allowbreak{} \(\{C_{2\perp}\mathbin{\Vert} C_{2e}\}\),\allowbreak{} \(\{C_{2\perp}\mathbin{\Vert} \sigma_{z}\}\),\allowbreak{} \(\{C_{2\perp}\mathbin{\Vert} \sigma_{x}\}\),\allowbreak{} \(\{C_{2\perp}\mathbin{\Vert} \sigma_{dc}\}\),\allowbreak{} \(\{C_{2\perp}\mathbin{\Vert} \sigma_{de}\}\)\(\bigr\}\)}{
  \MOOJointRow{\{E\mathbin{\Vert} E\}}{(0,1,0)}{0}{0}{(0,0,0)}{(0,0,0)}
  \MOOJointRow{\{E\mathbin{\Vert} C_{2z}\}}{(0,-1,0)}{0}{0}{(0,0,0)}{(0,0,0)}
  \MOOJointRow{\{E\mathbin{\Vert} C_{31}^{+}\}}{(0,0,1)}{0}{0}{(0,0,0)}{(0,0,0)}
  \MOOJointRow{\{E\mathbin{\Vert} C_{34}^{+}\}}{(0,0,-1)}{0}{0}{(0,0,0)}{(0,0,0)}
  \MOOJointRow{\{E\mathbin{\Vert} C_{31}^{-}\}}{(1,0,0)}{0}{0}{(0,0,0)}{(0,0,0)}
  \MOOJointRow{\{E\mathbin{\Vert} C_{33}^{-}\}}{(-1,0,0)}{0}{0}{(0,0,0)}{(0,0,0)}
}
\MOOJointClass{8}{b}{\(G_{b}=\bigl\{\)\(\{E\mathbin{\Vert} E\}\),\allowbreak{} \(\{E\mathbin{\Vert} C_{34}^{+}\}\),\allowbreak{} \(\{E\mathbin{\Vert} C_{34}^{-}\}\),\allowbreak{} \(\{E\mathbin{\Vert} I\}\),\allowbreak{} \(\{E\mathbin{\Vert} S_{64}^{-}\}\),\allowbreak{} \(\{E\mathbin{\Vert} S_{64}^{+}\}\),\allowbreak{} \(\{\Theta\mathbin{\Vert} E\}\),\allowbreak{} \(\{\Theta\mathbin{\Vert} C_{34}^{+}\}\),\allowbreak{} \(\{\Theta\mathbin{\Vert} C_{34}^{-}\}\),\allowbreak{} \(\{\Theta\mathbin{\Vert} I\}\),\allowbreak{} \(\{\Theta\mathbin{\Vert} S_{64}^{-}\}\),\allowbreak{} \(\{\Theta\mathbin{\Vert} S_{64}^{+}\}\),\allowbreak{} \(\{C_{2\perp}\Theta\mathbin{\Vert} C_{2a}\}\),\allowbreak{} \(\{C_{2\perp}\Theta\mathbin{\Vert} C_{2d}\}\),\allowbreak{} \(\{C_{2\perp}\Theta\mathbin{\Vert} C_{2e}\}\),\allowbreak{} \(\{C_{2\perp}\Theta\mathbin{\Vert} \sigma_{da}\}\),\allowbreak{} \(\{C_{2\perp}\Theta\mathbin{\Vert} \sigma_{dd}\}\),\allowbreak{} \(\{C_{2\perp}\Theta\mathbin{\Vert} \sigma_{de}\}\),\allowbreak{} \(\{C_{2\perp}\mathbin{\Vert} C_{2a}\}\),\allowbreak{} \(\{C_{2\perp}\mathbin{\Vert} C_{2d}\}\),\allowbreak{} \(\{C_{2\perp}\mathbin{\Vert} C_{2e}\}\),\allowbreak{} \(\{C_{2\perp}\mathbin{\Vert} \sigma_{da}\}\),\allowbreak{} \(\{C_{2\perp}\mathbin{\Vert} \sigma_{dd}\}\),\allowbreak{} \(\{C_{2\perp}\mathbin{\Vert} \sigma_{de}\}\)\(\bigr\}\)}{
  \MOOJointRow{\{E\mathbin{\Vert} E\}}{(1,-1,1)}{0}{0}{(0,0,0)}{(0,0,0)}
  \MOOJointRow{\{E\mathbin{\Vert} C_{2z}\}}{(-1,1,1)}{0}{0}{(0,0,0)}{(0,0,0)}
  \MOOJointRow{\{E\mathbin{\Vert} C_{2y}\}}{(-1,-1,-1)}{0}{0}{(0,0,0)}{(0,0,0)}
  \MOOJointRow{\{E\mathbin{\Vert} C_{2x}\}}{(1,1,-1)}{0}{0}{(0,0,0)}{(0,0,0)}
  \MOOJointRow{\{E\mathbin{\Vert} C_{2a}\}}{(-1,1,-1)}{0}{0}{(0,0,0)}{(0,0,0)}
  \MOOJointRow{\{E\mathbin{\Vert} C_{2b}\}}{(1,-1,-1)}{0}{0}{(0,0,0)}{(0,0,0)}
  \MOOJointRow{\{E\mathbin{\Vert} C_{4z}^{-}\}}{(-1,-1,1)}{0}{0}{(0,0,0)}{(0,0,0)}
  \MOOJointRow{\{E\mathbin{\Vert} C_{4z}^{+}\}}{(1,1,1)}{0}{0}{(0,0,0)}{(0,0,0)}
}
\MOOJointClass{12}{c}{\(G_{c}=\bigl\{\)\(\{E\mathbin{\Vert} E\}\),\allowbreak{} \(\{E\mathbin{\Vert} C_{2c}\}\),\allowbreak{} \(\{E\mathbin{\Vert} I\}\),\allowbreak{} \(\{E\mathbin{\Vert} \sigma_{dc}\}\),\allowbreak{} \(\{\Theta\mathbin{\Vert} E\}\),\allowbreak{} \(\{\Theta\mathbin{\Vert} C_{2c}\}\),\allowbreak{} \(\{\Theta\mathbin{\Vert} I\}\),\allowbreak{} \(\{\Theta\mathbin{\Vert} \sigma_{dc}\}\),\allowbreak{} \(\{C_{2\perp}\Theta\mathbin{\Vert} C_{2y}\}\),\allowbreak{} \(\{C_{2\perp}\Theta\mathbin{\Vert} C_{2e}\}\),\allowbreak{} \(\{C_{2\perp}\Theta\mathbin{\Vert} \sigma_{y}\}\),\allowbreak{} \(\{C_{2\perp}\Theta\mathbin{\Vert} \sigma_{de}\}\),\allowbreak{} \(\{C_{2\perp}\mathbin{\Vert} C_{2y}\}\),\allowbreak{} \(\{C_{2\perp}\mathbin{\Vert} C_{2e}\}\),\allowbreak{} \(\{C_{2\perp}\mathbin{\Vert} \sigma_{y}\}\),\allowbreak{} \(\{C_{2\perp}\mathbin{\Vert} \sigma_{de}\}\)\(\bigr\}\)}{
  \MOOJointRow{\{E\mathbin{\Vert} E\}}{(1,0,1)}{0}{0}{(0,0,0)}{(0,0,0)}
  \MOOJointRow{\{E\mathbin{\Vert} C_{2z}\}}{(-1,0,1)}{0}{0}{(0,0,0)}{(0,0,0)}
  \MOOJointRow{\{E\mathbin{\Vert} C_{2y}\}}{(-1,0,-1)}{0}{0}{(0,0,0)}{(0,0,0)}
  \MOOJointRow{\{E\mathbin{\Vert} C_{2x}\}}{(1,0,-1)}{0}{0}{(0,0,0)}{(0,0,0)}
  \MOOJointRow{\{E\mathbin{\Vert} C_{31}^{+}\}}{(1,1,0)}{0}{0}{(0,0,0)}{(0,0,0)}
  \MOOJointRow{\{E\mathbin{\Vert} C_{34}^{+}\}}{(1,-1,0)}{0}{0}{(0,0,0)}{(0,0,0)}
  \MOOJointRow{\{E\mathbin{\Vert} C_{33}^{+}\}}{(-1,-1,0)}{0}{0}{(0,0,0)}{(0,0,0)}
  \MOOJointRow{\{E\mathbin{\Vert} C_{32}^{+}\}}{(-1,1,0)}{0}{0}{(0,0,0)}{(0,0,0)}
  \MOOJointRow{\{E\mathbin{\Vert} C_{31}^{-}\}}{(0,1,1)}{0}{0}{(0,0,0)}{(0,0,0)}
  \MOOJointRow{\{E\mathbin{\Vert} C_{33}^{-}\}}{(0,1,-1)}{0}{0}{(0,0,0)}{(0,0,0)}
  \MOOJointRow{\{E\mathbin{\Vert} C_{32}^{-}\}}{(0,-1,-1)}{0}{0}{(0,0,0)}{(0,0,0)}
  \MOOJointRow{\{E\mathbin{\Vert} C_{34}^{-}\}}{(0,-1,1)}{0}{0}{(0,0,0)}{(0,0,0)}
}
\MOOJointClass{24}{d}{\(G_{d}=\bigl\{\)\(\{E\mathbin{\Vert} E\}\),\allowbreak{} \(\{E\mathbin{\Vert} I\}\),\allowbreak{} \(\{\Theta\mathbin{\Vert} E\}\),\allowbreak{} \(\{\Theta\mathbin{\Vert} I\}\),\allowbreak{} \(\{C_{2\perp}\Theta\mathbin{\Vert} C_{2y}\}\),\allowbreak{} \(\{C_{2\perp}\Theta\mathbin{\Vert} \sigma_{y}\}\),\allowbreak{} \(\{C_{2\perp}\mathbin{\Vert} C_{2y}\}\),\allowbreak{} \(\{C_{2\perp}\mathbin{\Vert} \sigma_{y}\}\)\(\bigr\}\)}{
  \MOOJointRow{\{E\mathbin{\Vert} E\}}{(n_{x},0,n_{z})}{0}{0}{(0,0,0)}{(0,0,0)}
  \MOOJointRow{\{E\mathbin{\Vert} C_{2z}\}}{(-n_{x},0,n_{z})}{0}{0}{(0,0,0)}{(0,0,0)}
  \MOOJointRow{\{E\mathbin{\Vert} C_{2y}\}}{(-n_{x},0,-n_{z})}{0}{0}{(0,0,0)}{(0,0,0)}
  \MOOJointRow{\{E\mathbin{\Vert} C_{2x}\}}{(n_{x},0,-n_{z})}{0}{0}{(0,0,0)}{(0,0,0)}
  \MOOJointRow{\{E\mathbin{\Vert} C_{31}^{+}\}}{(n_{z},n_{x},0)}{0}{0}{(0,0,0)}{(0,0,0)}
  \MOOJointRow{\{E\mathbin{\Vert} C_{34}^{+}\}}{(n_{z},-n_{x},0)}{0}{0}{(0,0,0)}{(0,0,0)}
  \MOOJointRow{\{E\mathbin{\Vert} C_{33}^{+}\}}{(-n_{z},-n_{x},0)}{0}{0}{(0,0,0)}{(0,0,0)}
  \MOOJointRow{\{E\mathbin{\Vert} C_{32}^{+}\}}{(-n_{z},n_{x},0)}{0}{0}{(0,0,0)}{(0,0,0)}
  \MOOJointRow{\{E\mathbin{\Vert} C_{31}^{-}\}}{(0,n_{z},n_{x})}{0}{0}{(0,0,0)}{(0,0,0)}
  \MOOJointRow{\{E\mathbin{\Vert} C_{33}^{-}\}}{(0,n_{z},-n_{x})}{0}{0}{(0,0,0)}{(0,0,0)}
  \MOOJointRow{\{E\mathbin{\Vert} C_{32}^{-}\}}{(0,-n_{z},-n_{x})}{0}{0}{(0,0,0)}{(0,0,0)}
  \MOOJointRow{\{E\mathbin{\Vert} C_{34}^{-}\}}{(0,-n_{z},n_{x})}{0}{0}{(0,0,0)}{(0,0,0)}
  \MOOJointRow{\{E\mathbin{\Vert} C_{2a}\}}{(0,n_{x},-n_{z})}{0}{0}{(0,0,0)}{(0,0,0)}
  \MOOJointRow{\{E\mathbin{\Vert} C_{2b}\}}{(0,-n_{x},-n_{z})}{0}{0}{(0,0,0)}{(0,0,0)}
  \MOOJointRow{\{E\mathbin{\Vert} C_{4z}^{-}\}}{(0,-n_{x},n_{z})}{0}{0}{(0,0,0)}{(0,0,0)}
  \MOOJointRow{\{E\mathbin{\Vert} C_{4z}^{+}\}}{(0,n_{x},n_{z})}{0}{0}{(0,0,0)}{(0,0,0)}
  \MOOJointRow{\{E\mathbin{\Vert} C_{4x}^{-}\}}{(n_{x},n_{z},0)}{0}{0}{(0,0,0)}{(0,0,0)}
  \MOOJointRow{\{E\mathbin{\Vert} C_{2d}\}}{(-n_{x},n_{z},0)}{0}{0}{(0,0,0)}{(0,0,0)}
  \MOOJointRow{\{E\mathbin{\Vert} C_{2f}\}}{(-n_{x},-n_{z},0)}{0}{0}{(0,0,0)}{(0,0,0)}
  \MOOJointRow{\{E\mathbin{\Vert} C_{4x}^{+}\}}{(n_{x},-n_{z},0)}{0}{0}{(0,0,0)}{(0,0,0)}
  \MOOJointRow{\{E\mathbin{\Vert} C_{4y}^{+}\}}{(n_{z},0,-n_{x})}{0}{0}{(0,0,0)}{(0,0,0)}
  \MOOJointRow{\{E\mathbin{\Vert} C_{2c}\}}{(n_{z},0,n_{x})}{0}{0}{(0,0,0)}{(0,0,0)}
  \MOOJointRow{\{E\mathbin{\Vert} C_{4y}^{-}\}}{(-n_{z},0,n_{x})}{0}{0}{(0,0,0)}{(0,0,0)}
  \MOOJointRow{\{E\mathbin{\Vert} C_{2e}\}}{(-n_{z},0,-n_{x})}{0}{0}{(0,0,0)}{(0,0,0)}
}
\MOOJointClass{24}{e}{\(G_{e}=\bigl\{\)\(\{E\mathbin{\Vert} E\}\),\allowbreak{} \(\{E\mathbin{\Vert} I\}\),\allowbreak{} \(\{\Theta\mathbin{\Vert} E\}\),\allowbreak{} \(\{\Theta\mathbin{\Vert} I\}\),\allowbreak{} \(\{C_{2\perp}\Theta\mathbin{\Vert} C_{2c}\}\),\allowbreak{} \(\{C_{2\perp}\Theta\mathbin{\Vert} \sigma_{dc}\}\),\allowbreak{} \(\{C_{2\perp}\mathbin{\Vert} C_{2c}\}\),\allowbreak{} \(\{C_{2\perp}\mathbin{\Vert} \sigma_{dc}\}\)\(\bigr\}\)}{
  \MOOJointRow{\{E\mathbin{\Vert} E\}}{(n_{x},n_{y},-n_{x})}{0}{0}{(0,0,0)}{(0,0,0)}
  \MOOJointRow{\{E\mathbin{\Vert} C_{2z}\}}{(-n_{x},-n_{y},-n_{x})}{0}{0}{(0,0,0)}{(0,0,0)}
  \MOOJointRow{\{E\mathbin{\Vert} C_{2y}\}}{(-n_{x},n_{y},n_{x})}{0}{0}{(0,0,0)}{(0,0,0)}
  \MOOJointRow{\{E\mathbin{\Vert} C_{2x}\}}{(n_{x},-n_{y},n_{x})}{0}{0}{(0,0,0)}{(0,0,0)}
  \MOOJointRow{\{E\mathbin{\Vert} C_{31}^{+}\}}{(-n_{x},n_{x},n_{y})}{0}{0}{(0,0,0)}{(0,0,0)}
  \MOOJointRow{\{E\mathbin{\Vert} C_{34}^{+}\}}{(-n_{x},-n_{x},-n_{y})}{0}{0}{(0,0,0)}{(0,0,0)}
  \MOOJointRow{\{E\mathbin{\Vert} C_{33}^{+}\}}{(n_{x},-n_{x},n_{y})}{0}{0}{(0,0,0)}{(0,0,0)}
  \MOOJointRow{\{E\mathbin{\Vert} C_{32}^{+}\}}{(n_{x},n_{x},-n_{y})}{0}{0}{(0,0,0)}{(0,0,0)}
  \MOOJointRow{\{E\mathbin{\Vert} C_{31}^{-}\}}{(n_{y},-n_{x},n_{x})}{0}{0}{(0,0,0)}{(0,0,0)}
  \MOOJointRow{\{E\mathbin{\Vert} C_{33}^{-}\}}{(-n_{y},-n_{x},-n_{x})}{0}{0}{(0,0,0)}{(0,0,0)}
  \MOOJointRow{\{E\mathbin{\Vert} C_{32}^{-}\}}{(n_{y},n_{x},-n_{x})}{0}{0}{(0,0,0)}{(0,0,0)}
  \MOOJointRow{\{E\mathbin{\Vert} C_{34}^{-}\}}{(-n_{y},n_{x},n_{x})}{0}{0}{(0,0,0)}{(0,0,0)}
  \MOOJointRow{\{E\mathbin{\Vert} C_{2a}\}}{(n_{y},n_{x},n_{x})}{0}{0}{(0,0,0)}{(0,0,0)}
  \MOOJointRow{\{E\mathbin{\Vert} C_{2b}\}}{(-n_{y},-n_{x},n_{x})}{0}{0}{(0,0,0)}{(0,0,0)}
  \MOOJointRow{\{E\mathbin{\Vert} C_{4z}^{-}\}}{(n_{y},-n_{x},-n_{x})}{0}{0}{(0,0,0)}{(0,0,0)}
  \MOOJointRow{\{E\mathbin{\Vert} C_{4z}^{+}\}}{(-n_{y},n_{x},-n_{x})}{0}{0}{(0,0,0)}{(0,0,0)}
  \MOOJointRow{\{E\mathbin{\Vert} C_{4x}^{-}\}}{(n_{x},-n_{x},-n_{y})}{0}{0}{(0,0,0)}{(0,0,0)}
  \MOOJointRow{\{E\mathbin{\Vert} C_{2d}\}}{(-n_{x},-n_{x},n_{y})}{0}{0}{(0,0,0)}{(0,0,0)}
  \MOOJointRow{\{E\mathbin{\Vert} C_{2f}\}}{(-n_{x},n_{x},-n_{y})}{0}{0}{(0,0,0)}{(0,0,0)}
  \MOOJointRow{\{E\mathbin{\Vert} C_{4x}^{+}\}}{(n_{x},n_{x},n_{y})}{0}{0}{(0,0,0)}{(0,0,0)}
  \MOOJointRow{\{E\mathbin{\Vert} C_{4y}^{+}\}}{(-n_{x},n_{y},-n_{x})}{0}{0}{(0,0,0)}{(0,0,0)}
  \MOOJointRow{\{E\mathbin{\Vert} C_{2c}\}}{(-n_{x},-n_{y},n_{x})}{0}{0}{(0,0,0)}{(0,0,0)}
  \MOOJointRow{\{E\mathbin{\Vert} C_{4y}^{-}\}}{(n_{x},n_{y},n_{x})}{0}{0}{(0,0,0)}{(0,0,0)}
  \MOOJointRow{\{E\mathbin{\Vert} C_{2e}\}}{(n_{x},-n_{y},-n_{x})}{0}{0}{(0,0,0)}{(0,0,0)}
}
\MOOJointClass{48}{f}{\(G_{f}=\bigl\{\)\(\{E\mathbin{\Vert} E\}\),\allowbreak{} \(\{E\mathbin{\Vert} I\}\),\allowbreak{} \(\{\Theta\mathbin{\Vert} E\}\),\allowbreak{} \(\{\Theta\mathbin{\Vert} I\}\)\(\bigr\}\)}{
  \MOOJointRow{\{E\mathbin{\Vert} E\}}{(n_{x},n_{y},n_{z})}{0}{0}{(0,0,0)}{(0,0,0)}
  \MOOJointRow{\{E\mathbin{\Vert} C_{2z}\}}{(-n_{x},-n_{y},n_{z})}{0}{0}{(0,0,0)}{(0,0,0)}
  \MOOJointRow{\{E\mathbin{\Vert} C_{2y}\}}{(-n_{x},n_{y},-n_{z})}{0}{0}{(0,0,0)}{(0,0,0)}
  \MOOJointRow{\{E\mathbin{\Vert} C_{2x}\}}{(n_{x},-n_{y},-n_{z})}{0}{0}{(0,0,0)}{(0,0,0)}
  \MOOJointRow{\{E\mathbin{\Vert} C_{31}^{+}\}}{(n_{z},n_{x},n_{y})}{0}{0}{(0,0,0)}{(0,0,0)}
  \MOOJointRow{\{E\mathbin{\Vert} C_{34}^{+}\}}{(n_{z},-n_{x},-n_{y})}{0}{0}{(0,0,0)}{(0,0,0)}
  \MOOJointRow{\{E\mathbin{\Vert} C_{33}^{+}\}}{(-n_{z},-n_{x},n_{y})}{0}{0}{(0,0,0)}{(0,0,0)}
  \MOOJointRow{\{E\mathbin{\Vert} C_{32}^{+}\}}{(-n_{z},n_{x},-n_{y})}{0}{0}{(0,0,0)}{(0,0,0)}
  \MOOJointRow{\{E\mathbin{\Vert} C_{31}^{-}\}}{(n_{y},n_{z},n_{x})}{0}{0}{(0,0,0)}{(0,0,0)}
  \MOOJointRow{\{E\mathbin{\Vert} C_{33}^{-}\}}{(-n_{y},n_{z},-n_{x})}{0}{0}{(0,0,0)}{(0,0,0)}
  \MOOJointRow{\{E\mathbin{\Vert} C_{32}^{-}\}}{(n_{y},-n_{z},-n_{x})}{0}{0}{(0,0,0)}{(0,0,0)}
  \MOOJointRow{\{E\mathbin{\Vert} C_{34}^{-}\}}{(-n_{y},-n_{z},n_{x})}{0}{0}{(0,0,0)}{(0,0,0)}
  \MOOJointRow{\{E\mathbin{\Vert} C_{2a}\}}{(n_{y},n_{x},-n_{z})}{0}{0}{(0,0,0)}{(0,0,0)}
  \MOOJointRow{\{E\mathbin{\Vert} C_{2b}\}}{(-n_{y},-n_{x},-n_{z})}{0}{0}{(0,0,0)}{(0,0,0)}
  \MOOJointRow{\{E\mathbin{\Vert} C_{4z}^{-}\}}{(n_{y},-n_{x},n_{z})}{0}{0}{(0,0,0)}{(0,0,0)}
  \MOOJointRow{\{E\mathbin{\Vert} C_{4z}^{+}\}}{(-n_{y},n_{x},n_{z})}{0}{0}{(0,0,0)}{(0,0,0)}
  \MOOJointRow{\{E\mathbin{\Vert} C_{4x}^{-}\}}{(n_{x},n_{z},-n_{y})}{0}{0}{(0,0,0)}{(0,0,0)}
  \MOOJointRow{\{E\mathbin{\Vert} C_{2d}\}}{(-n_{x},n_{z},n_{y})}{0}{0}{(0,0,0)}{(0,0,0)}
  \MOOJointRow{\{E\mathbin{\Vert} C_{2f}\}}{(-n_{x},-n_{z},-n_{y})}{0}{0}{(0,0,0)}{(0,0,0)}
  \MOOJointRow{\{E\mathbin{\Vert} C_{4x}^{+}\}}{(n_{x},-n_{z},n_{y})}{0}{0}{(0,0,0)}{(0,0,0)}
  \MOOJointRow{\{E\mathbin{\Vert} C_{4y}^{+}\}}{(n_{z},n_{y},-n_{x})}{0}{0}{(0,0,0)}{(0,0,0)}
  \MOOJointRow{\{E\mathbin{\Vert} C_{2c}\}}{(n_{z},-n_{y},n_{x})}{0}{0}{(0,0,0)}{(0,0,0)}
  \MOOJointRow{\{E\mathbin{\Vert} C_{4y}^{-}\}}{(-n_{z},n_{y},n_{x})}{0}{0}{(0,0,0)}{(0,0,0)}
  \MOOJointRow{\{E\mathbin{\Vert} C_{2e}\}}{(-n_{z},-n_{y},-n_{x})}{0}{0}{(0,0,0)}{(0,0,0)}
  \MOOJointRow{\{C_{2\perp}\Theta\mathbin{\Vert} E\}}{(-n_{x},-n_{y},-n_{z})}{0}{0}{(0,0,0)}{(0,0,0)}
  \MOOJointRow{\{C_{2\perp}\Theta\mathbin{\Vert} C_{2z}\}}{(n_{x},n_{y},-n_{z})}{0}{0}{(0,0,0)}{(0,0,0)}
  \MOOJointRow{\{C_{2\perp}\Theta\mathbin{\Vert} C_{2y}\}}{(n_{x},-n_{y},n_{z})}{0}{0}{(0,0,0)}{(0,0,0)}
  \MOOJointRow{\{C_{2\perp}\Theta\mathbin{\Vert} C_{2x}\}}{(-n_{x},n_{y},n_{z})}{0}{0}{(0,0,0)}{(0,0,0)}
  \MOOJointRow{\{C_{2\perp}\Theta\mathbin{\Vert} C_{31}^{+}\}}{(-n_{z},-n_{x},-n_{y})}{0}{0}{(0,0,0)}{(0,0,0)}
  \MOOJointRow{\{C_{2\perp}\Theta\mathbin{\Vert} C_{34}^{+}\}}{(-n_{z},n_{x},n_{y})}{0}{0}{(0,0,0)}{(0,0,0)}
  \MOOJointRow{\{C_{2\perp}\Theta\mathbin{\Vert} C_{33}^{+}\}}{(n_{z},n_{x},-n_{y})}{0}{0}{(0,0,0)}{(0,0,0)}
  \MOOJointRow{\{C_{2\perp}\Theta\mathbin{\Vert} C_{32}^{+}\}}{(n_{z},-n_{x},n_{y})}{0}{0}{(0,0,0)}{(0,0,0)}
  \MOOJointRow{\{C_{2\perp}\Theta\mathbin{\Vert} C_{31}^{-}\}}{(-n_{y},-n_{z},-n_{x})}{0}{0}{(0,0,0)}{(0,0,0)}
  \MOOJointRow{\{C_{2\perp}\Theta\mathbin{\Vert} C_{33}^{-}\}}{(n_{y},-n_{z},n_{x})}{0}{0}{(0,0,0)}{(0,0,0)}
  \MOOJointRow{\{C_{2\perp}\Theta\mathbin{\Vert} C_{32}^{-}\}}{(-n_{y},n_{z},n_{x})}{0}{0}{(0,0,0)}{(0,0,0)}
  \MOOJointRow{\{C_{2\perp}\Theta\mathbin{\Vert} C_{34}^{-}\}}{(n_{y},n_{z},-n_{x})}{0}{0}{(0,0,0)}{(0,0,0)}
  \MOOJointRow{\{C_{2\perp}\Theta\mathbin{\Vert} C_{2a}\}}{(-n_{y},-n_{x},n_{z})}{0}{0}{(0,0,0)}{(0,0,0)}
  \MOOJointRow{\{C_{2\perp}\Theta\mathbin{\Vert} C_{2b}\}}{(n_{y},n_{x},n_{z})}{0}{0}{(0,0,0)}{(0,0,0)}
  \MOOJointRow{\{C_{2\perp}\Theta\mathbin{\Vert} C_{4z}^{-}\}}{(-n_{y},n_{x},-n_{z})}{0}{0}{(0,0,0)}{(0,0,0)}
  \MOOJointRow{\{C_{2\perp}\Theta\mathbin{\Vert} C_{4z}^{+}\}}{(n_{y},-n_{x},-n_{z})}{0}{0}{(0,0,0)}{(0,0,0)}
  \MOOJointRow{\{C_{2\perp}\Theta\mathbin{\Vert} C_{4x}^{-}\}}{(-n_{x},-n_{z},n_{y})}{0}{0}{(0,0,0)}{(0,0,0)}
  \MOOJointRow{\{C_{2\perp}\Theta\mathbin{\Vert} C_{2d}\}}{(n_{x},-n_{z},-n_{y})}{0}{0}{(0,0,0)}{(0,0,0)}
  \MOOJointRow{\{C_{2\perp}\Theta\mathbin{\Vert} C_{2f}\}}{(n_{x},n_{z},n_{y})}{0}{0}{(0,0,0)}{(0,0,0)}
  \MOOJointRow{\{C_{2\perp}\Theta\mathbin{\Vert} C_{4x}^{+}\}}{(-n_{x},n_{z},-n_{y})}{0}{0}{(0,0,0)}{(0,0,0)}
  \MOOJointRow{\{C_{2\perp}\Theta\mathbin{\Vert} C_{4y}^{+}\}}{(-n_{z},-n_{y},n_{x})}{0}{0}{(0,0,0)}{(0,0,0)}
  \MOOJointRow{\{C_{2\perp}\Theta\mathbin{\Vert} C_{2c}\}}{(-n_{z},n_{y},-n_{x})}{0}{0}{(0,0,0)}{(0,0,0)}
  \MOOJointRow{\{C_{2\perp}\Theta\mathbin{\Vert} C_{4y}^{-}\}}{(n_{z},-n_{y},-n_{x})}{0}{0}{(0,0,0)}{(0,0,0)}
  \MOOJointRow{\{C_{2\perp}\Theta\mathbin{\Vert} C_{2e}\}}{(n_{z},n_{y},n_{x})}{0}{0}{(0,0,0)}{(0,0,0)}
}
\MOOJointEndTable

\end{landscape}
\endgroup

\clearpage

\phantomsection
\addcontentsline{toc}{section}{References}

\providecommand{\doi}[1]{\href{https://doi.org/#1}{\nolinkurl{#1}}}